\newif\ifdraft
\draftfalse
\newif\ifprintauthors
\printauthorsfalse
\newif\iftextonly
\textonlyfalse

\ifdefined\DRAFT\drafttrue\fi
\ifdefined\PRINTAUTHORS\printauthorstrue\fi
\ifdefined\TEXTONLY\textonlytrue\fi

\PassOptionsToPackage{table}{xcolor}

\ifdraft
    \iftextonly
        \documentclass[twocolumn,tighten,times,linenumbers,trackchanges, draft]{aastex631}
    \else
        \documentclass[twocolumn,tighten,times,linenumbers,trackchanges]{aastex631}
    \fi
\else
    \documentclass[twocolumn,tighten,times, table]{aastex631}
\fi

\usepackage[T1]{fontenc}

\usepackage{etex}
\usepackage{amsmath}

\usepackage{graphicx}
\usepackage{xspace}
\usepackage{acronym}
\usepackage{longtable}
\AtBeginEnvironment{longtable}{\tiny}
\usepackage{xcolor}
\definecolor{lightgray}{gray}{0.9}
\usepackage{booktabs}
\usepackage[caption=false]{subfig}
\usepackage{siunitx}

\newcommand\sifmt[2]{{\sisetup{#1}#2}}

\newcommand\sifmtmonedec[1]{\sifmt{round-mode=places,round-precision=-1}{#1}}

\ifdraft
    
    \let\keeptoday\today
    \def\today{\keeptoday, GitID {\normalfont\input{gitID.txt}}}
\fi

\newcommand\gwtc[1][?]{\mbox{GWTC\if#1?\else-#1\fi}}
\newcommand\thisgwtcversionmajor{6}
\newcommand\thisgwtcversionminor{0}
\newcommand\thisgwtcversionfull{\thisgwtcversionmajor.\thisgwtcversionminor}
\newcommand\thisgwtcversion\thisgwtcversionfull
\newcommand\thisgwtc{\gwtc[\thisgwtcversion]}

\newcommand{\AFRAME}{\soft{Aframe}\xspace}

\newcommand{\OfourCStartDate}{{{2025~January~28}}}
\newcommand{\OfourCStartTime}{{{17:00:00}}}
\newcommand{\OfourCEndDate}{{{2025~November~18}}}
\newcommand{\OfourCEndTime}{{{16:00:00}}}

\newcommand{\soft}[1]{\textsc{#1}}

\newcommand{\GSTLAL}{\soft{GstLAL}\xspace}
\newcommand{\CWB}{\soft{cWB}\xspace}
\newcommand{\CWBTWOG}{\soft{cWB-2G}\xspace}
\newcommand{\CWBBBH}{\soft{cWB-BBH}\xspace}
\newcommand{\PYCBC}{\soft{PyCBC}\xspace}
\newcommand{\MBTA}{\soft{MBTA}\xspace}
\newcommand{\SPIIR}{\soft{SPIIR}\xspace}
\newcommand{\BAYESWAVE}{\soft{BayesWave}\xspace}
\newcommand{\BILBY}{\soft{Bilby}\xspace}
\newcommand{\RIFT}{\soft{RIFT}\xspace}
\newcommand{\DINGO}{\soft{Dingo}\xspace}
\newcommand{\LALSUITE}{\soft{LALSuite}\xspace}
\newcommand{\ASIMOV}{\soft{Asimov}\xspace}
\newcommand{\PESUMMARY}{\soft{PESummary}\xspace}
\newcommand{\NUMPY}{\soft{NumPy}\xspace}
\newcommand{\SCIPY}{\soft{SciPy}\xspace}
\newcommand{\MATPLOTLIB}{\soft{Matplotlib}\xspace}
\newcommand{\SEABORN}{\soft{seaborn}\xspace}
\newcommand{\GWPY}{\soft{GWpy}\xspace}
\newcommand{\DYNESTY}{\soft{Dynesty}\xspace}

\newcommand{\IMRPhenomXPHMST}{\soft{IMRPhenomXPHM\_SpinTaylor}\xspace}
\newcommand{\SEOBNRFIVEPHM}{\soft{SEOBNRv5PHM}\xspace}
\newcommand{\IMRPhenomXPNR}{\soft{IMRPhenomXPNR}\xspace}
\newcommand{\IMRPhenomXPNRTidalTHREE}{\soft{IMRPhenomXP\_NRTidalv3}\xspace}
\newcommand{\IMRPhenomNSBH}{\soft{IMRPhenomNSBH}\xspace}
\newcommand{\SEOBNRFOURNRtidalTWONSBH}{\soft{SEOBNRv4\_ROM\_NRTidalv2\_NSBH}\xspace}
\newcommand{\SURSEVENDQFOUR}{\soft{NRSur7dq4}\xspace}

\DeclareSIUnit\parsec{pc}
\DeclareSIUnit\Mpc{\mega\parsec}
\DeclareSIUnit\yr{yr}
\DeclareSIUnit\GpcCubedYear{\giga\parsec\cubed\yr}

\newcommand{\OfourcDurationAnyTwoFraction}{{{\qty{54.301500118119534}{\percent}}}}
\newcommand{\OfourcDurationHLVFraction}{{{\qty{27.565831955272067}{\percent}}}}

\newcommand{\Msun}{\ensuremath{\mathit{M_\odot}}}

\newcommand{\massone}{\ensuremath{m_1}}
\newcommand{\masstwo}{\ensuremath{m_2}}
\newcommand{\Mc}{\ensuremath{\mathcal{M}}}
\newcommand{\Mtot}{\ensuremath{M}}
\newcommand{\Mf}{\ensuremath{M_\mathrm{f}}}
\newcommand{\mratio}{\ensuremath{q}}
\newcommand{\massratio}{\ensuremath{q}}

\newcommand{\mchirp}{\Mc}

\newcommand{\chieff}{\ensuremath{\chi_\mathrm{eff}}}
\newcommand{\chip}{\ensuremath{\chi_\mathrm{p}}}
\newcommand{\chif}{\ensuremath{\chi_\mathrm{f}}}
\newcommand{\spintilt}[1]{\ensuremath{\theta_{#1}}}
\newcommand{\spinone}{\ensuremath{\chi_1}}
\newcommand{\vecspinone}{\ensuremath{\boldsymbol{\chi}_1}}

\newcommand{\vecspintwo}{\ensuremath{\boldsymbol{\chi}_2}}

\newcommand{\DL}{\ensuremath{D_\mathrm{L}}}

\newcommand\PEpdfp{\ensuremath{p}}

\newcommand\PEpdf[2][?]{\ensuremath{\PEpdfp({#2}\ifx#1?\else | {#1}\fi)}}

\newcommand{\flow}{\ensuremath{f_\mathrm{low}}\xspace}
\newcommand{\fhi}{\ensuremath{f_\mathrm{high}}\xspace}

\newcommand{\SNR}[0]{\ac{SNR}\xspace}

\newcommand{\VT}{\ensuremath{\langle VT \rangle}\xspace}
\newcommand{\pastro}{\ensuremath{p_{\mathrm{astro}}}\xspace}
\newcommand{\pbbh}{\ensuremath{p_{\mathrm{BBH}}}\xspace}
\newcommand{\pbns}{\ensuremath{p_{\mathrm{BNS}}}\xspace}
\newcommand{\pnsbh}{\ensuremath{p_{\mathrm{NSBH}}}\xspace}

\newcommand{\printFAR}[2][\day^{-1}]{\ac{FAR} $< \qty{#2}{#1}$}
\newcommand{\printFARper}[2][\day]{\ac{FAR} $<1$ per $\qty{#2}{#1}$}

\usepackage{amstext}

\makeatletter
\@ifpackageloaded{cleveref}{
  \AtBeginDocument{
    \def\ltx@label#1{\cref@label{#1}}%
    \def\label@in@display@noarg#1{\cref@old@label@in@display{#1}}%
    \def\label@in@mmeasure@noarg#1{%
      \begingroup%
        \measuring@false%
        \cref@old@label@in@display{#1}%
      \endgroup}%
  }
}{}
\makeatother

\protected\def\protectedacused{\acused}

\acrodef{LIGO}[LIGO]{Laser Interferometer Gravitational-Wave Observatory}
\acrodef{LHO}[LHO]{\ac{LIGO} Hanford Observatory}
\acrodef{LLO}[LLO]{\ac{LIGO} Livingston Observatory}
\acrodef{KAGRA}[KAGRA]{KAGRA}\acused{KAGRA}
\acrodef{iKAGRA}[iKAGRA]{initial \ac{KAGRA}}
\acrodef{bKAGRA}[bKAGRA]{baseline \ac{KAGRA}}
\acrodef{GEO}[GEO\,600]{GEO\,600 \ac{GW} detector}
\acrodef{aLIGO}{Advanced \ac{LIGO}}
\acrodef{A+}{Advanced+ \ac{LIGO}}
\acrodef{Asharp}[\ensuremath{\text{A}^\sharp}]{\ac{LIGO} \acs{Asharp}}
\acrodef{AdV}{Advanced \acl{Virgo}}
\acrodef{AdV+}{Advanced \acl{Virgo}+}
\acrodef{Virgo}{Virgo}\acused{Virgo}
\acrodef{VirgoNEXT}[Virgo\_nEXT]{Virgo\_nEXT}\acused{VirgoNEXT}

\acrodef{LSC}[LSC]{\acs{LIGO} Scientific Collaboration}
\acrodef{LV}[LV]{\acs{LIGO}--\acs{Virgo} Collaboration\protect\protectedacused{LVC}}
\acrodef{LVC}[LV]{\acs{LIGO}--\acs{Virgo} Collaboration\protect\protectedacused{LV}}
\acrodef{LVK}[LVK]{\acs{LIGO}--\ac{Virgo}--\ac{KAGRA} Collaboration}
\acrodef{IGWN}[IGWN]{International \ac{GWH} Observatory Network}

\acrodef{O1}[O1]{first observing run}
\acrodef{O2}[O2]{second observing run}
\acrodef{O3}[O3]{third observing run}
\acrodef{O3a}[O3a]{first half of the third observing run}
\acrodef{O3b}[O3b]{second half of the third observing run}
\acrodef{O3GK}[O3GK]{observing run}
\acrodef{O4}[O4]{fourth observing run}
\acrodef{O4a}[O4a]{first part of the fourth observing run}
\acrodef{O4b}[O4b]{second part of the fourth observing run}
\acrodef{O4c}[O4c]{third (and final) part of the fourth observing run}
\acrodef{IR1}[IR1]{intermediate run 1}
\acrodef{O5}[O5]{fifth observing run}

\acrodef{BH}[BH]{black hole}
\acrodef{BBH}[BBH]{binary \ac{BH}}
\acrodef{BNS}[BNS]{binary \ac{NS}}
\acrodef{IMBH}[IMBH]{intermediate-mass \ac{BH}}
\acrodef{NS}[NS]{neutron star}
\acrodef{BHNS}[BHNS]{\ac{BH}--\ac{NS} binary}
\acrodefplural{BHNS}[BHNSs]{\ac{BH}--\ac{NS} binaries}
\acrodef{NSBH}[NSBH]{\ac{NS}--\ac{BH} binary}
\acrodefplural{NSBH}[NSBHs]{\ac{NS}--\ac{BH} binaries}
\acrodef{PBH}[PBH]{primordial \ac{BH}}
\acrodef{CBC}[CBC]{compact binary coalescence}

\acrodef{GW}[GW]{gravitational wave\protect\protectedacused{GWH}}
\acrodef{GWH}[GW]{gravitational-wave\protect\protectedacused{GW}}
\acrodef{IFO}[IFO]{interferometer}
\acrodef{SNR}[SNR]{signal-to-noise ratio}
\acrodef{FAR}[FAR]{false-alarm rate}
\acrodef{IFAR}[IFAR]{inverse false-alarm rate}
\acrodef{FAP}[FAP]{false alarm probability}
\acrodef{PSD}[PSD]{power spectral density}
\acrodef{GR}[GR]{general relativity}
\acrodef{NR}[NR]{numerical relativity}
\acrodef{PN}[PN]{post-Newtonian}
\acrodef{EOB}[EOB]{effective-one-body}
\acrodef{ROM}[ROM]{reduced-order model}
\acrodef{IMR}[IMR]{inspiral--merger--ringdown}
\acrodef{PDF}[pdf]{probability density function}
\acrodef{PE}[PE]{parameter estimation}
\acrodef{CI}[CI]{credible interval}
\acrodef{CL}[CL]{credible level}
\acrodef{EOS}[EoS]{equation of state}
\acrodef{KLD}[KLD]{Kullback--Leibler divergence}
\acrodef{JSD}[JSD]{Jensen--Shannon divergence}
\acrodef{GCN}[GCN]{General Coordinates Network}
\acrodef{GWTC}[GWTC]{Gravitational-Wave Transient Catalog}
\acrodef{GWOSC}[GWOSC]{Gravitational Wave Open Science Center}
\acrodef{WDM}[WDM]{Wilson--Daubechies--Meyer}
\acrodef{DQR}[DQR]{data-quality report}

\acrodef{CWB}[cWB]{coherent WaveBurst}
\acrodef{LAL}[LAL]{\ac{LIGO} algorithm library}

\acrodef{CHRoCC}{central heating radius of curvature correction}
\acrodef{NonSENS}{non-stationary estimation and noise subtraction}
\acrodef{RF}{radio frequency}
\acrodef{PNC}{phase noise cancellation}
\acrodef{ASC}{alignment sensing and control}
\acrodef{WFS}{wave-front sensing}
\acrodef{BPC}{beam position control}
\acrodef{ADS}{alignment dither systems}
\acrodef{OMC}{output mode cleaner}
\acrodef{LVDTs}{linear variable differential transformers}
\acrodef{GAS}{geometrical anti-spring}

\acrodef{PTA}{Pulsar Timing Array}

\expandafter\def\csname GW250129_035022_FULLNAME\endcsname{\reviewed{GW250129\_035022}}
\expandafter\def\csname GW250129_170803_FULLNAME\endcsname{\reviewed{GW250129\_170803}}
\expandafter\def\csname GW250131_031041_FULLNAME\endcsname{\reviewed{GW250131\_031041}}
\expandafter\def\csname GW250202_184902_FULLNAME\endcsname{\reviewed{GW250202\_184902}}
\expandafter\def\csname GW250204_052240_FULLNAME\endcsname{\reviewed{GW250204\_052240}}
\expandafter\def\csname GW250204_055259_FULLNAME\endcsname{\reviewed{GW250204\_055259}}
\expandafter\def\csname GW250205_103541_FULLNAME\endcsname{\reviewed{GW250205\_103541}}
\expandafter\def\csname GW250205_215215_FULLNAME\endcsname{\reviewed{GW250205\_215215}}
\expandafter\def\csname GW250206_212530_FULLNAME\endcsname{\reviewed{GW250206\_212530}}
\expandafter\def\csname GW250207_115645_FULLNAME\endcsname{\reviewed{GW250207\_115645}}
\expandafter\def\csname GW250207_160944_FULLNAME\endcsname{\reviewed{GW250207\_160944}}
\expandafter\def\csname GW250208_035106_FULLNAME\endcsname{\reviewed{GW250208\_035106}}
\expandafter\def\csname GW250208_112702_FULLNAME\endcsname{\reviewed{GW250208\_112702}}
\expandafter\def\csname GW250209_211438_FULLNAME\endcsname{\reviewed{GW250209\_211438}}
\expandafter\def\csname GW250210_123213_FULLNAME\endcsname{\reviewed{GW250210\_123213}}
\expandafter\def\csname GW250211_022546_FULLNAME\endcsname{\reviewed{GW250211\_022546}}
\expandafter\def\csname GW250211_043543_FULLNAME\endcsname{\reviewed{GW250211\_043543}}
\expandafter\def\csname GW250213_151127_FULLNAME\endcsname{\reviewed{GW250213\_151127}}
\expandafter\def\csname GW250226_224838_FULLNAME\endcsname{\reviewed{GW250226\_224838}}
\expandafter\def\csname GW250227_001245_FULLNAME\endcsname{\reviewed{GW250227\_001245}}
\expandafter\def\csname GW250228_013839_FULLNAME\endcsname{\reviewed{GW250228\_013839}}
\expandafter\def\csname GW250304_014131_FULLNAME\endcsname{\reviewed{GW250304\_014131}}
\expandafter\def\csname GW250304_062245_FULLNAME\endcsname{\reviewed{GW250304\_062245}}
\expandafter\def\csname GW250313_022623_FULLNAME\endcsname{\reviewed{GW250313\_022623}}
\expandafter\def\csname GW250315_015805_FULLNAME\endcsname{\reviewed{GW250315\_015805}}
\expandafter\def\csname GW250319_062536_FULLNAME\endcsname{\reviewed{GW250319\_062536}}
\expandafter\def\csname GW250319_125814_FULLNAME\endcsname{\reviewed{GW250319\_125814}}
\expandafter\def\csname GW250321_024326_FULLNAME\endcsname{\reviewed{GW250321\_024326}}
\expandafter\def\csname GW250326_015406_FULLNAME\endcsname{\reviewed{GW250326\_015406}}
\expandafter\def\csname GW250327_015331_FULLNAME\endcsname{\reviewed{GW250327\_015331}}
\expandafter\def\csname GW250328_054027_FULLNAME\endcsname{\reviewed{GW250328\_054027}}
\expandafter\def\csname GW250331_013448_FULLNAME\endcsname{\reviewed{GW250331\_013448}}
\expandafter\def\csname GW250619_203353_FULLNAME\endcsname{\reviewed{GW250619\_203353}}
\expandafter\def\csname GW250628_182319_FULLNAME\endcsname{\reviewed{GW250628\_182319}}
\expandafter\def\csname GW250629_055036_FULLNAME\endcsname{\reviewed{GW250629\_055036}}
\expandafter\def\csname GW250629_121304_FULLNAME\endcsname{\reviewed{GW250629\_121304}}
\expandafter\def\csname GW250701_203440_FULLNAME\endcsname{\reviewed{GW250701\_203440}}
\expandafter\def\csname GW250701_231746_FULLNAME\endcsname{\reviewed{GW250701\_231746}}
\expandafter\def\csname GW250702_133200_FULLNAME\endcsname{\reviewed{GW250702\_133200}}
\expandafter\def\csname GW250704_043048_FULLNAME\endcsname{\reviewed{GW250704\_043048}}
\expandafter\def\csname GW250704_132820_FULLNAME\endcsname{\reviewed{GW250704\_132820}}
\expandafter\def\csname GW250705_162956_FULLNAME\endcsname{\reviewed{GW250705\_162956}}
\expandafter\def\csname GW250711_032725_FULLNAME\endcsname{\reviewed{GW250711\_032725}}
\expandafter\def\csname GW250711_064646_FULLNAME\endcsname{\reviewed{GW250711\_064646}}
\expandafter\def\csname GW250712_142532_FULLNAME\endcsname{\reviewed{GW250712\_142532}}
\expandafter\def\csname GW250717_090104_FULLNAME\endcsname{\reviewed{GW250717\_090104}}
\expandafter\def\csname GW250725_040944_FULLNAME\endcsname{\reviewed{GW250725\_040944}}
\expandafter\def\csname GW250725_042050_FULLNAME\endcsname{\reviewed{GW250725\_042050}}
\expandafter\def\csname GW250726_082815_FULLNAME\endcsname{\reviewed{GW250726\_082815}}
\expandafter\def\csname GW250727_180329_FULLNAME\endcsname{\reviewed{GW250727\_180329}}
\expandafter\def\csname GW250727_200148_FULLNAME\endcsname{\reviewed{GW250727\_200148}}
\expandafter\def\csname GW250727_220426_FULLNAME\endcsname{\reviewed{GW250727\_220426}}
\expandafter\def\csname GW250802_202512_FULLNAME\endcsname{\reviewed{GW250802\_202512}}
\expandafter\def\csname GW250802_223937_FULLNAME\endcsname{\reviewed{GW250802\_223937}}
\expandafter\def\csname GW250804_005531_FULLNAME\endcsname{\reviewed{GW250804\_005531}}
\expandafter\def\csname GW250805_134908_FULLNAME\endcsname{\reviewed{GW250805\_134908}}
\expandafter\def\csname GW250806_074831_FULLNAME\endcsname{\reviewed{GW250806\_074831}}
\expandafter\def\csname GW250810_024336_FULLNAME\endcsname{\reviewed{GW250810\_024336}}
\expandafter\def\csname GW250810_091103_FULLNAME\endcsname{\reviewed{GW250810\_091103}}
\expandafter\def\csname GW250810_142357_FULLNAME\endcsname{\reviewed{GW250810\_142357}}
\expandafter\def\csname GW250813_021200_FULLNAME\endcsname{\reviewed{GW250813\_021200}}
\expandafter\def\csname GW250815_155141_FULLNAME\endcsname{\reviewed{GW250815\_155141}}
\expandafter\def\csname GW250816_090243_FULLNAME\endcsname{\reviewed{GW250816\_090243}}
\expandafter\def\csname GW250818_020858_FULLNAME\endcsname{\reviewed{GW250818\_020858}}
\expandafter\def\csname GW250827_012757_FULLNAME\endcsname{\reviewed{GW250827\_012757}}
\expandafter\def\csname GW250827_224940_FULLNAME\endcsname{\reviewed{GW250827\_224940}}
\expandafter\def\csname GW250830_032709_FULLNAME\endcsname{\reviewed{GW250830\_032709}}
\expandafter\def\csname GW250830_102418_FULLNAME\endcsname{\reviewed{GW250830\_102418}}
\expandafter\def\csname GW250901_185941_FULLNAME\endcsname{\reviewed{GW250901\_185941}}
\expandafter\def\csname GW250903_191818_FULLNAME\endcsname{\reviewed{GW250903\_191818}}
\expandafter\def\csname GW250904_033307_FULLNAME\endcsname{\reviewed{GW250904\_033307}}
\expandafter\def\csname GW250904_102208_FULLNAME\endcsname{\reviewed{GW250904\_102208}}
\expandafter\def\csname GW250904_134952_FULLNAME\endcsname{\reviewed{GW250904\_134952}}
\expandafter\def\csname GW250906_122359_FULLNAME\endcsname{\reviewed{GW250906\_122359}}
\expandafter\def\csname GW250908_143428_FULLNAME\endcsname{\reviewed{GW250908\_143428}}
\expandafter\def\csname GW250911_074639_FULLNAME\endcsname{\reviewed{GW250911\_074639}}
\expandafter\def\csname GW250912_064008_FULLNAME\endcsname{\reviewed{GW250912\_064008}}
\expandafter\def\csname GW250912_200417_FULLNAME\endcsname{\reviewed{GW250912\_200417}}
\expandafter\def\csname GW250917_132154_FULLNAME\endcsname{\reviewed{GW250917\_132154}}
\expandafter\def\csname GW250926_021111_FULLNAME\endcsname{\reviewed{GW250926\_021111}}
\expandafter\def\csname GW250927_152448_FULLNAME\endcsname{\reviewed{GW250927\_152448}}
\expandafter\def\csname GW250927_173041_FULLNAME\endcsname{\reviewed{GW250927\_173041}}
\expandafter\def\csname GW250929_002732_FULLNAME\endcsname{\reviewed{GW250929\_002732}}
\expandafter\def\csname GW250929_024108_FULLNAME\endcsname{\reviewed{GW250929\_024108}}
\expandafter\def\csname GW251006_233717_FULLNAME\endcsname{\reviewed{GW251006\_233717}}
\expandafter\def\csname GW251007_073016_FULLNAME\endcsname{\reviewed{GW251007\_073016}}
\expandafter\def\csname GW251013_024414_FULLNAME\endcsname{\reviewed{GW251013\_024414}}
\expandafter\def\csname GW251014_113323_FULLNAME\endcsname{\reviewed{GW251014\_113323}}
\expandafter\def\csname GW251016_125505_FULLNAME\endcsname{\reviewed{GW251016\_125505}}
\expandafter\def\csname GW251018_152547_FULLNAME\endcsname{\reviewed{GW251018\_152547}}
\expandafter\def\csname GW251021_032215_FULLNAME\endcsname{\reviewed{GW251021\_032215}}
\expandafter\def\csname GW251026_211605_FULLNAME\endcsname{\reviewed{GW251026\_211605}}
\expandafter\def\csname GW251031_185915_FULLNAME\endcsname{\reviewed{GW251031\_185915}}
\expandafter\def\csname GW251103_220526_FULLNAME\endcsname{\reviewed{GW251103\_220526}}
\expandafter\def\csname GW251105_125919_FULLNAME\endcsname{\reviewed{GW251105\_125919}}
\expandafter\def\csname GW251108_103243_FULLNAME\endcsname{\reviewed{GW251108\_103243}}
\expandafter\def\csname GW251108_173726_FULLNAME\endcsname{\reviewed{GW251108\_173726}}
\expandafter\def\csname GW251108_191328_FULLNAME\endcsname{\reviewed{GW251108\_191328}}
\expandafter\def\csname GW251110_054357_FULLNAME\endcsname{\reviewed{GW251110\_054357}}
\expandafter\def\csname GW251116_232221_FULLNAME\endcsname{\reviewed{GW251116\_232221}}
\expandafter\def\csname GW251117_213833_FULLNAME\endcsname{\reviewed{GW251117\_213833}}
\newcommand{\FULLNAME}[1]{\csname #1_FULLNAME\endcsname}

\expandafter\def\csname GW250129_035022_SNAME\endcsname{\reviewed{S250129p}}
\expandafter\def\csname GW250129_170803_SNAME\endcsname{\reviewed{S250129cz}}
\expandafter\def\csname GW250131_031041_SNAME\endcsname{\reviewed{S250131q}}
\expandafter\def\csname GW250202_184902_SNAME\endcsname{\reviewed{S250202cu}}
\expandafter\def\csname GW250204_052240_SNAME\endcsname{\reviewed{S250204ar}}
\expandafter\def\csname GW250204_055259_SNAME\endcsname{\reviewed{S250204ax}}
\expandafter\def\csname GW250205_103541_SNAME\endcsname{\reviewed{S250205bk}}
\expandafter\def\csname GW250205_215215_SNAME\endcsname{\reviewed{S250205ee}}
\expandafter\def\csname GW250206_212530_SNAME\endcsname{\reviewed{S250206dm}}
\expandafter\def\csname GW250207_115645_SNAME\endcsname{\reviewed{S250207bg}}
\expandafter\def\csname GW250207_160944_SNAME\endcsname{\reviewed{S250207da}}
\expandafter\def\csname GW250208_035106_SNAME\endcsname{\reviewed{S250208ad}}
\expandafter\def\csname GW250208_112702_SNAME\endcsname{\reviewed{S250208bx}}
\expandafter\def\csname GW250209_211438_SNAME\endcsname{\reviewed{S250209eb}}
\expandafter\def\csname GW250210_123213_SNAME\endcsname{\reviewed{S250210ef}}
\expandafter\def\csname GW250211_022546_SNAME\endcsname{\reviewed{S250211aa}}
\expandafter\def\csname GW250211_043543_SNAME\endcsname{\reviewed{S250211be}}
\expandafter\def\csname GW250213_151127_SNAME\endcsname{\reviewed{S250213dg}}
\expandafter\def\csname GW250226_224838_SNAME\endcsname{\reviewed{S250226dl}}
\expandafter\def\csname GW250227_001245_SNAME\endcsname{\reviewed{S250227e}}
\expandafter\def\csname GW250228_013839_SNAME\endcsname{\reviewed{S250228p}}
\expandafter\def\csname GW250304_014131_SNAME\endcsname{\reviewed{S250304s}}
\expandafter\def\csname GW250304_062245_SNAME\endcsname{\reviewed{S250304cb}}
\expandafter\def\csname GW250313_022623_SNAME\endcsname{\reviewed{S250313aj}}
\expandafter\def\csname GW250315_015805_SNAME\endcsname{\reviewed{S250315ab}}
\expandafter\def\csname GW250319_062536_SNAME\endcsname{\reviewed{S250319bu}}
\expandafter\def\csname GW250319_125814_SNAME\endcsname{\reviewed{S250319ee}}
\expandafter\def\csname GW250321_024326_SNAME\endcsname{\reviewed{S250321l}}
\expandafter\def\csname GW250326_015406_SNAME\endcsname{\reviewed{S250326y}}
\expandafter\def\csname GW250327_015331_SNAME\endcsname{\reviewed{S250327u}}
\expandafter\def\csname GW250328_054027_SNAME\endcsname{\reviewed{S250328ae}}
\expandafter\def\csname GW250331_013448_SNAME\endcsname{\reviewed{S250331o}}
\expandafter\def\csname GW250619_203353_SNAME\endcsname{\reviewed{S250619ca}}
\expandafter\def\csname GW250628_182319_SNAME\endcsname{\reviewed{S250628am}}
\expandafter\def\csname GW250629_055036_SNAME\endcsname{\reviewed{S250629ae}}
\expandafter\def\csname GW250629_121304_SNAME\endcsname{\reviewed{S250629bs}}
\expandafter\def\csname GW250701_203440_SNAME\endcsname{\reviewed{S250701bp}}
\expandafter\def\csname GW250701_231746_SNAME\endcsname{\reviewed{S250701bq}}
\expandafter\def\csname GW250702_133200_SNAME\endcsname{\reviewed{S250702n}}
\expandafter\def\csname GW250704_043048_SNAME\endcsname{\reviewed{S250704ab}}
\expandafter\def\csname GW250704_132820_SNAME\endcsname{\reviewed{S250704bm}}
\expandafter\def\csname GW250705_162956_SNAME\endcsname{\reviewed{S250705cb}}
\expandafter\def\csname GW250711_032725_SNAME\endcsname{\reviewed{S250711q}}
\expandafter\def\csname GW250711_064646_SNAME\endcsname{\reviewed{S250711al}}
\expandafter\def\csname GW250712_142532_SNAME\endcsname{\reviewed{S250712cd}}
\expandafter\def\csname GW250717_090104_SNAME\endcsname{\reviewed{S250717x}}
\expandafter\def\csname GW250725_040944_SNAME\endcsname{\reviewed{S250725j}}
\expandafter\def\csname GW250725_042050_SNAME\endcsname{\reviewed{S250725l}}
\expandafter\def\csname GW250726_082815_SNAME\endcsname{\reviewed{S250726ak}}
\expandafter\def\csname GW250727_180329_SNAME\endcsname{\reviewed{S250727cl}}
\expandafter\def\csname GW250727_200148_SNAME\endcsname{\reviewed{S250727dc}}
\expandafter\def\csname GW250727_220426_SNAME\endcsname{\reviewed{S250727dk}}
\expandafter\def\csname GW250802_202512_SNAME\endcsname{\reviewed{S250802dn}}
\expandafter\def\csname GW250802_223937_SNAME\endcsname{\reviewed{S250802ef}}
\expandafter\def\csname GW250804_005531_SNAME\endcsname{\reviewed{S250804e}}
\expandafter\def\csname GW250805_134908_SNAME\endcsname{\reviewed{S250805eg}}
\expandafter\def\csname GW250806_074831_SNAME\endcsname{\reviewed{S250806bl}}
\expandafter\def\csname GW250810_024336_SNAME\endcsname{\reviewed{S250810w}}
\expandafter\def\csname GW250810_091103_SNAME\endcsname{\reviewed{S250810dl}}
\expandafter\def\csname GW250810_142357_SNAME\endcsname{\reviewed{S250810ck}}
\expandafter\def\csname GW250813_021200_SNAME\endcsname{\reviewed{S250813k}}
\expandafter\def\csname GW250815_155141_SNAME\endcsname{\reviewed{S250815be}}
\expandafter\def\csname GW250816_090243_SNAME\endcsname{\reviewed{S250816cv}}
\expandafter\def\csname GW250818_020858_SNAME\endcsname{\reviewed{S250818t}}
\expandafter\def\csname GW250827_012757_SNAME\endcsname{\reviewed{S250827l}}
\expandafter\def\csname GW250827_224940_SNAME\endcsname{\reviewed{S250827fo}}
\expandafter\def\csname GW250830_032709_SNAME\endcsname{\reviewed{S250830m}}
\expandafter\def\csname GW250830_102418_SNAME\endcsname{\reviewed{S250830bp}}
\expandafter\def\csname GW250901_185941_SNAME\endcsname{\reviewed{S250901cb}}
\expandafter\def\csname GW250903_191818_SNAME\endcsname{\reviewed{S250903er}}
\expandafter\def\csname GW250904_033307_SNAME\endcsname{\reviewed{S250904ae}}
\expandafter\def\csname GW250904_102208_SNAME\endcsname{\reviewed{S250904br}}
\expandafter\def\csname GW250904_134952_SNAME\endcsname{\reviewed{S250904cv}}
\expandafter\def\csname GW250906_122359_SNAME\endcsname{\reviewed{S250906ca}}
\expandafter\def\csname GW250908_143428_SNAME\endcsname{\reviewed{S250908y}}
\expandafter\def\csname GW250911_074639_SNAME\endcsname{\reviewed{S250911ac}}
\expandafter\def\csname GW250912_064008_SNAME\endcsname{\reviewed{S250912f}}
\expandafter\def\csname GW250912_200417_SNAME\endcsname{\reviewed{S250912x}}
\expandafter\def\csname GW250917_132154_SNAME\endcsname{\reviewed{S250917aq}}
\expandafter\def\csname GW250926_021111_SNAME\endcsname{\reviewed{S250926s}}
\expandafter\def\csname GW250927_152448_SNAME\endcsname{\reviewed{S250927ck}}
\expandafter\def\csname GW250927_173041_SNAME\endcsname{\reviewed{S250927cy}}
\expandafter\def\csname GW250929_002732_SNAME\endcsname{\reviewed{S250929c}}
\expandafter\def\csname GW250929_024108_SNAME\endcsname{\reviewed{S250929s}}
\expandafter\def\csname GW251006_233717_SNAME\endcsname{\reviewed{S251006dd}}
\expandafter\def\csname GW251007_073016_SNAME\endcsname{\reviewed{S251007bk}}
\expandafter\def\csname GW251013_024414_SNAME\endcsname{\reviewed{S251013x}}
\expandafter\def\csname GW251014_113323_SNAME\endcsname{\reviewed{S251014cn}}
\expandafter\def\csname GW251016_125505_SNAME\endcsname{\reviewed{S251016be}}
\expandafter\def\csname GW251018_152547_SNAME\endcsname{\reviewed{S251018bi}}
\expandafter\def\csname GW251021_032215_SNAME\endcsname{\reviewed{S251021u}}
\expandafter\def\csname GW251026_211605_SNAME\endcsname{\reviewed{S251026bn}}
\expandafter\def\csname GW251031_185915_SNAME\endcsname{\reviewed{S251031cq}}
\expandafter\def\csname GW251103_220526_SNAME\endcsname{\reviewed{S251103f}}
\expandafter\def\csname GW251105_125919_SNAME\endcsname{\reviewed{S251105aj}}
\expandafter\def\csname GW251108_103243_SNAME\endcsname{\reviewed{S251108dn}}
\expandafter\def\csname GW251108_173726_SNAME\endcsname{\reviewed{S251108er}}
\expandafter\def\csname GW251108_191328_SNAME\endcsname{\reviewed{S251108fi}}
\expandafter\def\csname GW251110_054357_SNAME\endcsname{\reviewed{S251110au}}
\expandafter\def\csname GW251116_232221_SNAME\endcsname{\reviewed{S251116en}}
\expandafter\def\csname GW251117_213833_SNAME\endcsname{\reviewed{S251117dq}}
\newcommand{\SNAME}[1]{\csname #1_SNAME\endcsname}

\expandafter\def\csname GW250129_035022_NNAME\endcsname{\reviewed{GW250129\_035022}}
\expandafter\def\csname GW250129_170803_NNAME\endcsname{\reviewed{GW250129\_170803}}
\expandafter\def\csname GW250131_031041_NNAME\endcsname{\reviewed{GW250131\_031041}}
\expandafter\def\csname GW250202_184902_NNAME\endcsname{\reviewed{GW250202\_184902}}
\expandafter\def\csname GW250204_052240_NNAME\endcsname{\reviewed{GW250204\_052240}}
\expandafter\def\csname GW250204_055259_NNAME\endcsname{\reviewed{GW250204\_055259}}
\expandafter\def\csname GW250205_103541_NNAME\endcsname{\reviewed{GW250205\_103541}}
\expandafter\def\csname GW250205_215215_NNAME\endcsname{\reviewed{GW250205\_215215}}
\expandafter\def\csname GW250206_212530_NNAME\endcsname{\reviewed{GW250206\_212530}}
\expandafter\def\csname GW250207_115645_NNAME\endcsname{\reviewed{GW250207\_115645}}
\expandafter\def\csname GW250207_160944_NNAME\endcsname{\reviewed{GW250207\_160944}}
\expandafter\def\csname GW250208_035106_NNAME\endcsname{\reviewed{GW250208\_035106}}
\expandafter\def\csname GW250208_112702_NNAME\endcsname{\reviewed{GW250208\_112702}}
\expandafter\def\csname GW250209_211438_NNAME\endcsname{\reviewed{GW250209\_211438}}
\expandafter\def\csname GW250210_123213_NNAME\endcsname{\reviewed{GW250210\_123213}}
\expandafter\def\csname GW250211_022546_NNAME\endcsname{\reviewed{GW250211\_022546}}
\expandafter\def\csname GW250211_043543_NNAME\endcsname{\reviewed{GW250211\_043543}}
\expandafter\def\csname GW250213_151127_NNAME\endcsname{\reviewed{GW250213\_151127}}
\expandafter\def\csname GW250226_224838_NNAME\endcsname{\reviewed{GW250226\_224838}}
\expandafter\def\csname GW250227_001245_NNAME\endcsname{\reviewed{GW250227\_001245}}
\expandafter\def\csname GW250228_013839_NNAME\endcsname{\reviewed{GW250228\_013839}}
\expandafter\def\csname GW250304_014131_NNAME\endcsname{\reviewed{GW250304\_014131}}
\expandafter\def\csname GW250304_062245_NNAME\endcsname{\reviewed{GW250304\_062245}}
\expandafter\def\csname GW250313_022623_NNAME\endcsname{\reviewed{GW250313\_022623}}
\expandafter\def\csname GW250315_015805_NNAME\endcsname{\reviewed{GW250315\_015805}}
\expandafter\def\csname GW250319_062536_NNAME\endcsname{\reviewed{GW250319\_062536}}
\expandafter\def\csname GW250319_125814_NNAME\endcsname{\reviewed{GW250319\_125814}}
\expandafter\def\csname GW250321_024326_NNAME\endcsname{\reviewed{GW250321\_024326}}
\expandafter\def\csname GW250326_015406_NNAME\endcsname{\reviewed{GW250326\_015406}}
\expandafter\def\csname GW250327_015331_NNAME\endcsname{\reviewed{GW250327\_015331}}
\expandafter\def\csname GW250328_054027_NNAME\endcsname{\reviewed{GW250328\_054027}}
\expandafter\def\csname GW250331_013448_NNAME\endcsname{\reviewed{GW250331\_013448}}
\expandafter\def\csname GW250619_203353_NNAME\endcsname{\reviewed{GW250619\_203353}}
\expandafter\def\csname GW250628_182319_NNAME\endcsname{\reviewed{GW250628\_182319}}
\expandafter\def\csname GW250629_055036_NNAME\endcsname{\reviewed{GW250629\_055036}}
\expandafter\def\csname GW250629_121304_NNAME\endcsname{\reviewed{GW250629\_121304}}
\expandafter\def\csname GW250701_203440_NNAME\endcsname{\reviewed{GW250701\_203440}}
\expandafter\def\csname GW250701_231746_NNAME\endcsname{\reviewed{GW250701\_231746}}
\expandafter\def\csname GW250702_133200_NNAME\endcsname{\reviewed{GW250702\_133200}}
\expandafter\def\csname GW250704_043048_NNAME\endcsname{\reviewed{GW250704\_043048}}
\expandafter\def\csname GW250704_132820_NNAME\endcsname{\reviewed{GW250704\_132820}}
\expandafter\def\csname GW250705_162956_NNAME\endcsname{\reviewed{GW250705\_162956}}
\expandafter\def\csname GW250711_032725_NNAME\endcsname{\reviewed{GW250711\_032725}}
\expandafter\def\csname GW250711_064646_NNAME\endcsname{\reviewed{GW250711\_064646}}
\expandafter\def\csname GW250712_142532_NNAME\endcsname{\reviewed{GW250712\_142532}}
\expandafter\def\csname GW250717_090104_NNAME\endcsname{\reviewed{GW250717\_090104}}
\expandafter\def\csname GW250725_040944_NNAME\endcsname{\reviewed{GW250725\_040944}}
\expandafter\def\csname GW250725_042050_NNAME\endcsname{\reviewed{GW250725\_042050}}
\expandafter\def\csname GW250726_082815_NNAME\endcsname{\reviewed{GW250726\_082815}}
\expandafter\def\csname GW250727_180329_NNAME\endcsname{\reviewed{GW250727\_180329}}
\expandafter\def\csname GW250727_200148_NNAME\endcsname{\reviewed{GW250727\_200148}}
\expandafter\def\csname GW250727_220426_NNAME\endcsname{\reviewed{GW250727\_220426}}
\expandafter\def\csname GW250802_202512_NNAME\endcsname{\reviewed{GW250802\_202512}}
\expandafter\def\csname GW250802_223937_NNAME\endcsname{\reviewed{GW250802\_223937}}
\expandafter\def\csname GW250804_005531_NNAME\endcsname{\reviewed{GW250804\_005531}}
\expandafter\def\csname GW250805_134908_NNAME\endcsname{\reviewed{GW250805\_134908}}
\expandafter\def\csname GW250806_074831_NNAME\endcsname{\reviewed{GW250806\_074831}}
\expandafter\def\csname GW250810_024336_NNAME\endcsname{\reviewed{GW250810\_024336}}
\expandafter\def\csname GW250810_091103_NNAME\endcsname{\reviewed{GW250810\_091103}}
\expandafter\def\csname GW250810_142357_NNAME\endcsname{\reviewed{GW250810\_142357}}
\expandafter\def\csname GW250813_021200_NNAME\endcsname{\reviewed{GW250813\_021200}}
\expandafter\def\csname GW250815_155141_NNAME\endcsname{\reviewed{GW250815\_155141}}
\expandafter\def\csname GW250816_090243_NNAME\endcsname{\reviewed{GW250816\_090243}}
\expandafter\def\csname GW250818_020858_NNAME\endcsname{\reviewed{GW250818\_020858}}
\expandafter\def\csname GW250827_012757_NNAME\endcsname{\reviewed{GW250827\_012757}}
\expandafter\def\csname GW250827_224940_NNAME\endcsname{\reviewed{GW250827\_224940}}
\expandafter\def\csname GW250830_032709_NNAME\endcsname{\reviewed{GW250830\_032709}}
\expandafter\def\csname GW250830_102418_NNAME\endcsname{\reviewed{GW250830\_102418}}
\expandafter\def\csname GW250901_185941_NNAME\endcsname{\reviewed{GW250901\_185941}}
\expandafter\def\csname GW250903_191818_NNAME\endcsname{\reviewed{GW250903\_191818}}
\expandafter\def\csname GW250904_033307_NNAME\endcsname{\reviewed{GW250904\_033307}}
\expandafter\def\csname GW250904_102208_NNAME\endcsname{\reviewed{GW250904\_102208}}
\expandafter\def\csname GW250904_134952_NNAME\endcsname{\reviewed{GW250904\_134952}}
\expandafter\def\csname GW250906_122359_NNAME\endcsname{\reviewed{GW250906\_122359}}
\expandafter\def\csname GW250908_143428_NNAME\endcsname{\reviewed{GW250908\_143428}}
\expandafter\def\csname GW250911_074639_NNAME\endcsname{\reviewed{GW250911\_074639}}
\expandafter\def\csname GW250912_064008_NNAME\endcsname{\reviewed{GW250912\_064008}}
\expandafter\def\csname GW250912_200417_NNAME\endcsname{\reviewed{GW250912\_200417}}
\expandafter\def\csname GW250917_132154_NNAME\endcsname{\reviewed{GW250917\_132154}}
\expandafter\def\csname GW250926_021111_NNAME\endcsname{\reviewed{GW250926\_021111}}
\expandafter\def\csname GW250927_152448_NNAME\endcsname{\reviewed{GW250927\_152448}}
\expandafter\def\csname GW250927_173041_NNAME\endcsname{\reviewed{GW250927\_173041}}
\expandafter\def\csname GW250929_002732_NNAME\endcsname{\reviewed{GW250929\_002732}}
\expandafter\def\csname GW250929_024108_NNAME\endcsname{\reviewed{GW250929\_024108}}
\expandafter\def\csname GW251006_233717_NNAME\endcsname{\reviewed{GW251006\_233717}}
\expandafter\def\csname GW251007_073016_NNAME\endcsname{\reviewed{GW251007\_073016}}
\expandafter\def\csname GW251013_024414_NNAME\endcsname{\reviewed{GW251013\_024414}}
\expandafter\def\csname GW251014_113323_NNAME\endcsname{\reviewed{GW251014\_113323}}
\expandafter\def\csname GW251016_125505_NNAME\endcsname{\reviewed{GW251016\_125505}}
\expandafter\def\csname GW251018_152547_NNAME\endcsname{\reviewed{GW251018\_152547}}
\expandafter\def\csname GW251021_032215_NNAME\endcsname{\reviewed{GW251021\_032215}}
\expandafter\def\csname GW251026_211605_NNAME\endcsname{\reviewed{GW251026\_211605}}
\expandafter\def\csname GW251031_185915_NNAME\endcsname{\reviewed{GW251031\_185915}}
\expandafter\def\csname GW251103_220526_NNAME\endcsname{\reviewed{GW251103\_220526}}
\expandafter\def\csname GW251105_125919_NNAME\endcsname{\reviewed{GW251105\_125919}}
\expandafter\def\csname GW251108_103243_NNAME\endcsname{\reviewed{GW251108\_103243}}
\expandafter\def\csname GW251108_173726_NNAME\endcsname{\reviewed{GW251108\_173726}}
\expandafter\def\csname GW251108_191328_NNAME\endcsname{\reviewed{GW251108\_191328}}
\expandafter\def\csname GW251110_054357_NNAME\endcsname{\reviewed{GW251110\_054357}}
\expandafter\def\csname GW251116_232221_NNAME\endcsname{\reviewed{GW251116\_232221}}
\expandafter\def\csname GW251117_213833_NNAME\endcsname{\reviewed{GW251117\_213833}}

\expandafter\def\csname GW250129_035022_MINIMALNAME\endcsname{\reviewed{GW250129\_03}}
\expandafter\def\csname GW250129_170803_MINIMALNAME\endcsname{\reviewed{GW250129\_17}}
\expandafter\def\csname GW250131_031041_MINIMALNAME\endcsname{\reviewed{GW250131}}
\expandafter\def\csname GW250202_184902_MINIMALNAME\endcsname{\reviewed{GW250202}}
\expandafter\def\csname GW250204_052240_MINIMALNAME\endcsname{\reviewed{GW250204\_0522}}
\expandafter\def\csname GW250204_055259_MINIMALNAME\endcsname{\reviewed{GW250204\_0552}}
\expandafter\def\csname GW250205_103541_MINIMALNAME\endcsname{\reviewed{GW250205\_10}}
\expandafter\def\csname GW250205_215215_MINIMALNAME\endcsname{\reviewed{GW250205\_21}}
\expandafter\def\csname GW250206_212530_MINIMALNAME\endcsname{\reviewed{GW250206}}
\expandafter\def\csname GW250207_115645_MINIMALNAME\endcsname{\reviewed{GW250207\_11}}
\expandafter\def\csname GW250207_160944_MINIMALNAME\endcsname{\reviewed{GW250207\_16}}
\expandafter\def\csname GW250208_035106_MINIMALNAME\endcsname{\reviewed{GW250208\_03}}
\expandafter\def\csname GW250208_112702_MINIMALNAME\endcsname{\reviewed{GW250208\_11}}
\expandafter\def\csname GW250209_211438_MINIMALNAME\endcsname{\reviewed{GW250209}}
\expandafter\def\csname GW250210_123213_MINIMALNAME\endcsname{\reviewed{GW250210}}
\expandafter\def\csname GW250211_022546_MINIMALNAME\endcsname{\reviewed{GW250211\_02}}
\expandafter\def\csname GW250211_043543_MINIMALNAME\endcsname{\reviewed{GW250211\_04}}
\expandafter\def\csname GW250213_151127_MINIMALNAME\endcsname{\reviewed{GW250213}}
\expandafter\def\csname GW250226_224838_MINIMALNAME\endcsname{\reviewed{GW250226}}
\expandafter\def\csname GW250227_001245_MINIMALNAME\endcsname{\reviewed{GW250227}}
\expandafter\def\csname GW250228_013839_MINIMALNAME\endcsname{\reviewed{GW250228}}
\expandafter\def\csname GW250304_014131_MINIMALNAME\endcsname{\reviewed{GW250304\_01}}
\expandafter\def\csname GW250304_062245_MINIMALNAME\endcsname{\reviewed{GW250304\_06}}
\expandafter\def\csname GW250313_022623_MINIMALNAME\endcsname{\reviewed{GW250313}}
\expandafter\def\csname GW250315_015805_MINIMALNAME\endcsname{\reviewed{GW250315}}
\expandafter\def\csname GW250319_062536_MINIMALNAME\endcsname{\reviewed{GW250319\_06}}
\expandafter\def\csname GW250319_125814_MINIMALNAME\endcsname{\reviewed{GW250319\_12}}
\expandafter\def\csname GW250321_024326_MINIMALNAME\endcsname{\reviewed{GW250321}}
\expandafter\def\csname GW250326_015406_MINIMALNAME\endcsname{\reviewed{GW250326}}
\expandafter\def\csname GW250327_015331_MINIMALNAME\endcsname{\reviewed{GW250327}}
\expandafter\def\csname GW250328_054027_MINIMALNAME\endcsname{\reviewed{GW250328}}
\expandafter\def\csname GW250331_013448_MINIMALNAME\endcsname{\reviewed{GW250331}}
\expandafter\def\csname GW250619_203353_MINIMALNAME\endcsname{\reviewed{GW250619}}
\expandafter\def\csname GW250628_182319_MINIMALNAME\endcsname{\reviewed{GW250628}}
\expandafter\def\csname GW250629_055036_MINIMALNAME\endcsname{\reviewed{GW250629\_05}}
\expandafter\def\csname GW250629_121304_MINIMALNAME\endcsname{\reviewed{GW250629\_12}}
\expandafter\def\csname GW250701_203440_MINIMALNAME\endcsname{\reviewed{GW250701\_20}}
\expandafter\def\csname GW250701_231746_MINIMALNAME\endcsname{\reviewed{GW250701\_23}}
\expandafter\def\csname GW250702_133200_MINIMALNAME\endcsname{\reviewed{GW250702}}
\expandafter\def\csname GW250704_043048_MINIMALNAME\endcsname{\reviewed{GW250704\_04}}
\expandafter\def\csname GW250704_132820_MINIMALNAME\endcsname{\reviewed{GW250704\_13}}
\expandafter\def\csname GW250705_162956_MINIMALNAME\endcsname{\reviewed{GW250705}}
\expandafter\def\csname GW250711_032725_MINIMALNAME\endcsname{\reviewed{GW250711\_03}}
\expandafter\def\csname GW250711_064646_MINIMALNAME\endcsname{\reviewed{GW250711\_06}}
\expandafter\def\csname GW250712_142532_MINIMALNAME\endcsname{\reviewed{GW250712}}
\expandafter\def\csname GW250717_090104_MINIMALNAME\endcsname{\reviewed{GW250717}}
\expandafter\def\csname GW250725_040944_MINIMALNAME\endcsname{\reviewed{GW250725\_0409}}
\expandafter\def\csname GW250725_042050_MINIMALNAME\endcsname{\reviewed{GW250725\_0420}}
\expandafter\def\csname GW250726_082815_MINIMALNAME\endcsname{\reviewed{GW250726}}
\expandafter\def\csname GW250727_180329_MINIMALNAME\endcsname{\reviewed{GW250727\_18}}
\expandafter\def\csname GW250727_200148_MINIMALNAME\endcsname{\reviewed{GW250727\_20}}
\expandafter\def\csname GW250727_220426_MINIMALNAME\endcsname{\reviewed{GW250727\_22}}
\expandafter\def\csname GW250802_202512_MINIMALNAME\endcsname{\reviewed{GW250802\_20}}
\expandafter\def\csname GW250802_223937_MINIMALNAME\endcsname{\reviewed{GW250802\_22}}
\expandafter\def\csname GW250804_005531_MINIMALNAME\endcsname{\reviewed{GW250804}}
\expandafter\def\csname GW250805_134908_MINIMALNAME\endcsname{\reviewed{GW250805}}
\expandafter\def\csname GW250806_074831_MINIMALNAME\endcsname{\reviewed{GW250806}}
\expandafter\def\csname GW250810_024336_MINIMALNAME\endcsname{\reviewed{GW250810\_02}}
\expandafter\def\csname GW250810_091103_MINIMALNAME\endcsname{\reviewed{GW250810\_09}}
\expandafter\def\csname GW250810_142357_MINIMALNAME\endcsname{\reviewed{GW250810\_14}}
\expandafter\def\csname GW250813_021200_MINIMALNAME\endcsname{\reviewed{GW250813}}
\expandafter\def\csname GW250815_155141_MINIMALNAME\endcsname{\reviewed{GW250815}}
\expandafter\def\csname GW250816_090243_MINIMALNAME\endcsname{\reviewed{GW250816}}
\expandafter\def\csname GW250818_020858_MINIMALNAME\endcsname{\reviewed{GW250818}}
\expandafter\def\csname GW250827_012757_MINIMALNAME\endcsname{\reviewed{GW250827\_01}}
\expandafter\def\csname GW250827_224940_MINIMALNAME\endcsname{\reviewed{GW250827\_22}}
\expandafter\def\csname GW250830_032709_MINIMALNAME\endcsname{\reviewed{GW250830\_03}}
\expandafter\def\csname GW250830_102418_MINIMALNAME\endcsname{\reviewed{GW250830\_10}}
\expandafter\def\csname GW250901_185941_MINIMALNAME\endcsname{\reviewed{GW250901}}
\expandafter\def\csname GW250903_191818_MINIMALNAME\endcsname{\reviewed{GW250903}}
\expandafter\def\csname GW250904_033307_MINIMALNAME\endcsname{\reviewed{GW250904\_03}}
\expandafter\def\csname GW250904_102208_MINIMALNAME\endcsname{\reviewed{GW250904\_10}}
\expandafter\def\csname GW250904_134952_MINIMALNAME\endcsname{\reviewed{GW250904\_13}}
\expandafter\def\csname GW250906_122359_MINIMALNAME\endcsname{\reviewed{GW250906}}
\expandafter\def\csname GW250908_143428_MINIMALNAME\endcsname{\reviewed{GW250908}}
\expandafter\def\csname GW250911_074639_MINIMALNAME\endcsname{\reviewed{GW250911}}
\expandafter\def\csname GW250912_064008_MINIMALNAME\endcsname{\reviewed{GW250912\_06}}
\expandafter\def\csname GW250912_200417_MINIMALNAME\endcsname{\reviewed{GW250912\_20}}
\expandafter\def\csname GW250917_132154_MINIMALNAME\endcsname{\reviewed{GW250917}}
\expandafter\def\csname GW250926_021111_MINIMALNAME\endcsname{\reviewed{GW250926}}
\expandafter\def\csname GW250927_152448_MINIMALNAME\endcsname{\reviewed{GW250927\_15}}
\expandafter\def\csname GW250927_173041_MINIMALNAME\endcsname{\reviewed{GW250927\_17}}
\expandafter\def\csname GW250929_002732_MINIMALNAME\endcsname{\reviewed{GW250929\_00}}
\expandafter\def\csname GW250929_024108_MINIMALNAME\endcsname{\reviewed{GW250929\_02}}
\expandafter\def\csname GW251006_233717_MINIMALNAME\endcsname{\reviewed{GW251006}}
\expandafter\def\csname GW251007_073016_MINIMALNAME\endcsname{\reviewed{GW251007}}
\expandafter\def\csname GW251013_024414_MINIMALNAME\endcsname{\reviewed{GW251013}}
\expandafter\def\csname GW251014_113323_MINIMALNAME\endcsname{\reviewed{GW251014}}
\expandafter\def\csname GW251016_125505_MINIMALNAME\endcsname{\reviewed{GW251016}}
\expandafter\def\csname GW251018_152547_MINIMALNAME\endcsname{\reviewed{GW251018}}
\expandafter\def\csname GW251021_032215_MINIMALNAME\endcsname{\reviewed{GW251021}}
\expandafter\def\csname GW251026_211605_MINIMALNAME\endcsname{\reviewed{GW251026}}
\expandafter\def\csname GW251031_185915_MINIMALNAME\endcsname{\reviewed{GW251031}}
\expandafter\def\csname GW251103_220526_MINIMALNAME\endcsname{\reviewed{GW251103}}
\expandafter\def\csname GW251105_125919_MINIMALNAME\endcsname{\reviewed{GW251105}}
\expandafter\def\csname GW251108_103243_MINIMALNAME\endcsname{\reviewed{GW251108\_10}}
\expandafter\def\csname GW251108_173726_MINIMALNAME\endcsname{\reviewed{GW251108\_17}}
\expandafter\def\csname GW251108_191328_MINIMALNAME\endcsname{\reviewed{GW251108\_19}}
\expandafter\def\csname GW251110_054357_MINIMALNAME\endcsname{\reviewed{GW251110}}
\expandafter\def\csname GW251116_232221_MINIMALNAME\endcsname{\reviewed{GW251116}}
\expandafter\def\csname GW251117_213833_MINIMALNAME\endcsname{\reviewed{GW251117}}

\expandafter\def\csname GW250129_035022_NAME\endcsname{\reviewed{GW250129_035022}}
\expandafter\def\csname GW250129_170803_NAME\endcsname{\reviewed{GW250129_170803}}
\expandafter\def\csname GW250131_031041_NAME\endcsname{\reviewed{GW250131_031041}}
\expandafter\def\csname GW250202_184902_NAME\endcsname{\reviewed{GW250202_184902}}
\expandafter\def\csname GW250204_052240_NAME\endcsname{\reviewed{GW250204_052240}}
\expandafter\def\csname GW250204_055259_NAME\endcsname{\reviewed{GW250204_055259}}
\expandafter\def\csname GW250205_103541_NAME\endcsname{\reviewed{GW250205_103541}}
\expandafter\def\csname GW250205_215215_NAME\endcsname{\reviewed{GW250205_215215}}
\expandafter\def\csname GW250206_212530_NAME\endcsname{\reviewed{GW250206_212530}}
\expandafter\def\csname GW250207_115645_NAME\endcsname{\reviewed{GW250207_115645}}
\expandafter\def\csname GW250207_160944_NAME\endcsname{\reviewed{GW250207_160944}}
\expandafter\def\csname GW250208_035106_NAME\endcsname{\reviewed{GW250208_035106}}
\expandafter\def\csname GW250208_112702_NAME\endcsname{\reviewed{GW250208_112702}}
\expandafter\def\csname GW250209_211438_NAME\endcsname{\reviewed{GW250209_211438}}
\expandafter\def\csname GW250210_123213_NAME\endcsname{\reviewed{GW250210_123213}}
\expandafter\def\csname GW250211_022546_NAME\endcsname{\reviewed{GW250211_022546}}
\expandafter\def\csname GW250211_043543_NAME\endcsname{\reviewed{GW250211_043543}}
\expandafter\def\csname GW250213_151127_NAME\endcsname{\reviewed{GW250213_151127}}
\expandafter\def\csname GW250226_224838_NAME\endcsname{\reviewed{GW250226_224838}}
\expandafter\def\csname GW250227_001245_NAME\endcsname{\reviewed{GW250227_001245}}
\expandafter\def\csname GW250228_013839_NAME\endcsname{\reviewed{GW250228_013839}}
\expandafter\def\csname GW250304_014131_NAME\endcsname{\reviewed{GW250304_014131}}
\expandafter\def\csname GW250304_062245_NAME\endcsname{\reviewed{GW250304_062245}}
\expandafter\def\csname GW250313_022623_NAME\endcsname{\reviewed{GW250313_022623}}
\expandafter\def\csname GW250315_015805_NAME\endcsname{\reviewed{GW250315_015805}}
\expandafter\def\csname GW250319_062536_NAME\endcsname{\reviewed{GW250319_062536}}
\expandafter\def\csname GW250319_125814_NAME\endcsname{\reviewed{GW250319_125814}}
\expandafter\def\csname GW250321_024326_NAME\endcsname{\reviewed{GW250321_024326}}
\expandafter\def\csname GW250326_015406_NAME\endcsname{\reviewed{GW250326_015406}}
\expandafter\def\csname GW250327_015331_NAME\endcsname{\reviewed{GW250327_015331}}
\expandafter\def\csname GW250328_054027_NAME\endcsname{\reviewed{GW250328_054027}}
\expandafter\def\csname GW250331_013448_NAME\endcsname{\reviewed{GW250331_013448}}
\expandafter\def\csname GW250619_203353_NAME\endcsname{\reviewed{GW250619_203353}}
\expandafter\def\csname GW250628_182319_NAME\endcsname{\reviewed{GW250628_182319}}
\expandafter\def\csname GW250629_055036_NAME\endcsname{\reviewed{GW250629_055036}}
\expandafter\def\csname GW250629_121304_NAME\endcsname{\reviewed{GW250629_121304}}
\expandafter\def\csname GW250701_203440_NAME\endcsname{\reviewed{GW250701_203440}}
\expandafter\def\csname GW250701_231746_NAME\endcsname{\reviewed{GW250701_231746}}
\expandafter\def\csname GW250702_133200_NAME\endcsname{\reviewed{GW250702_133200}}
\expandafter\def\csname GW250704_043048_NAME\endcsname{\reviewed{GW250704_043048}}
\expandafter\def\csname GW250704_132820_NAME\endcsname{\reviewed{GW250704_132820}}
\expandafter\def\csname GW250705_162956_NAME\endcsname{\reviewed{GW250705_162956}}
\expandafter\def\csname GW250711_032725_NAME\endcsname{\reviewed{GW250711_032725}}
\expandafter\def\csname GW250711_064646_NAME\endcsname{\reviewed{GW250711_064646}}
\expandafter\def\csname GW250712_142532_NAME\endcsname{\reviewed{GW250712_142532}}
\expandafter\def\csname GW250717_090104_NAME\endcsname{\reviewed{GW250717_090104}}
\expandafter\def\csname GW250725_040944_NAME\endcsname{\reviewed{GW250725_040944}}
\expandafter\def\csname GW250725_042050_NAME\endcsname{\reviewed{GW250725_042050}}
\expandafter\def\csname GW250726_082815_NAME\endcsname{\reviewed{GW250726_082815}}
\expandafter\def\csname GW250727_180329_NAME\endcsname{\reviewed{GW250727_180329}}
\expandafter\def\csname GW250727_200148_NAME\endcsname{\reviewed{GW250727_200148}}
\expandafter\def\csname GW250727_220426_NAME\endcsname{\reviewed{GW250727_220426}}
\expandafter\def\csname GW250802_202512_NAME\endcsname{\reviewed{GW250802_202512}}
\expandafter\def\csname GW250802_223937_NAME\endcsname{\reviewed{GW250802_223937}}
\expandafter\def\csname GW250804_005531_NAME\endcsname{\reviewed{GW250804_005531}}
\expandafter\def\csname GW250805_134908_NAME\endcsname{\reviewed{GW250805_134908}}
\expandafter\def\csname GW250806_074831_NAME\endcsname{\reviewed{GW250806_074831}}
\expandafter\def\csname GW250810_024336_NAME\endcsname{\reviewed{GW250810_024336}}
\expandafter\def\csname GW250810_091103_NAME\endcsname{\reviewed{GW250810_091103}}
\expandafter\def\csname GW250810_142357_NAME\endcsname{\reviewed{GW250810_142357}}
\expandafter\def\csname GW250813_021200_NAME\endcsname{\reviewed{GW250813_021200}}
\expandafter\def\csname GW250815_155141_NAME\endcsname{\reviewed{GW250815_155141}}
\expandafter\def\csname GW250816_090243_NAME\endcsname{\reviewed{GW250816_090243}}
\expandafter\def\csname GW250818_020858_NAME\endcsname{\reviewed{GW250818_020858}}
\expandafter\def\csname GW250827_012757_NAME\endcsname{\reviewed{GW250827_012757}}
\expandafter\def\csname GW250827_224940_NAME\endcsname{\reviewed{GW250827_224940}}
\expandafter\def\csname GW250830_032709_NAME\endcsname{\reviewed{GW250830_032709}}
\expandafter\def\csname GW250830_102418_NAME\endcsname{\reviewed{GW250830_102418}}
\expandafter\def\csname GW250901_185941_NAME\endcsname{\reviewed{GW250901_185941}}
\expandafter\def\csname GW250903_191818_NAME\endcsname{\reviewed{GW250903_191818}}
\expandafter\def\csname GW250904_033307_NAME\endcsname{\reviewed{GW250904_033307}}
\expandafter\def\csname GW250904_102208_NAME\endcsname{\reviewed{GW250904_102208}}
\expandafter\def\csname GW250904_134952_NAME\endcsname{\reviewed{GW250904_134952}}
\expandafter\def\csname GW250906_122359_NAME\endcsname{\reviewed{GW250906_122359}}
\expandafter\def\csname GW250908_143428_NAME\endcsname{\reviewed{GW250908_143428}}
\expandafter\def\csname GW250911_074639_NAME\endcsname{\reviewed{GW250911_074639}}
\expandafter\def\csname GW250912_064008_NAME\endcsname{\reviewed{GW250912_064008}}
\expandafter\def\csname GW250912_200417_NAME\endcsname{\reviewed{GW250912_200417}}
\expandafter\def\csname GW250917_132154_NAME\endcsname{\reviewed{GW250917_132154}}
\expandafter\def\csname GW250926_021111_NAME\endcsname{\reviewed{GW250926_021111}}
\expandafter\def\csname GW250927_152448_NAME\endcsname{\reviewed{GW250927_152448}}
\expandafter\def\csname GW250927_173041_NAME\endcsname{\reviewed{GW250927_173041}}
\expandafter\def\csname GW250929_002732_NAME\endcsname{\reviewed{GW250929_002732}}
\expandafter\def\csname GW250929_024108_NAME\endcsname{\reviewed{GW250929_024108}}
\expandafter\def\csname GW251006_233717_NAME\endcsname{\reviewed{GW251006_233717}}
\expandafter\def\csname GW251007_073016_NAME\endcsname{\reviewed{GW251007_073016}}
\expandafter\def\csname GW251013_024414_NAME\endcsname{\reviewed{GW251013_024414}}
\expandafter\def\csname GW251014_113323_NAME\endcsname{\reviewed{GW251014_113323}}
\expandafter\def\csname GW251016_125505_NAME\endcsname{\reviewed{GW251016_125505}}
\expandafter\def\csname GW251018_152547_NAME\endcsname{\reviewed{GW251018_152547}}
\expandafter\def\csname GW251021_032215_NAME\endcsname{\reviewed{GW251021_032215}}
\expandafter\def\csname GW251026_211605_NAME\endcsname{\reviewed{GW251026_211605}}
\expandafter\def\csname GW251031_185915_NAME\endcsname{\reviewed{GW251031_185915}}
\expandafter\def\csname GW251103_220526_NAME\endcsname{\reviewed{GW251103_220526}}
\expandafter\def\csname GW251105_125919_NAME\endcsname{\reviewed{GW251105_125919}}
\expandafter\def\csname GW251108_103243_NAME\endcsname{\reviewed{GW251108_103243}}
\expandafter\def\csname GW251108_173726_NAME\endcsname{\reviewed{GW251108_173726}}
\expandafter\def\csname GW251108_191328_NAME\endcsname{\reviewed{GW251108_191328}}
\expandafter\def\csname GW251110_054357_NAME\endcsname{\reviewed{GW251110_054357}}
\expandafter\def\csname GW251116_232221_NAME\endcsname{\reviewed{GW251116_232221}}
\expandafter\def\csname GW251117_213833_NAME\endcsname{\reviewed{GW251117_213833}}

\DeclareRobustCommand{\NUMGWTCFIVEEVENTSNOTVETOED}{\reviewed{390}}

\DeclareRobustCommand{\TOTALEVENTSNOTVETOED}{\reviewed{490}}

\DeclareRobustCommand{\NUMSNRGTTWENTY}{\reviewed{7}}

\DeclareRobustCommand{\ALLTRIGGERS}{\reviewed{1423}}

\DeclareRobustCommand{\ALLABOVEPASTROTHRESHTRIGGERS}{\reviewed{101}}

\DeclareRobustCommand{\ALLABOVEPASTROTHRESHTRIGGERSNOTVETOED}{\reviewed{100}}

\DeclareRobustCommand{\ALLBELOWFARTHRESHTRIGGERSNOTVETOED}{\reviewed{67}}

\DeclareRobustCommand{\ALLSIGNIFICANTTRIGGERSNOTVETOED}{\reviewed{67}}

\DeclareRobustCommand{\ALLBELOWFARTHRESHTRIGGERSNOTVETOED}{\reviewed{67}}

\DeclareRobustCommand{\ALLSUBTHRESHTRIGGERS}{\reviewed{1322}}

\DeclareRobustCommand{\NUMSIGONLINE}{\reviewed{77}}

\DeclareRobustCommand{\ALLOFOURBNOTVETOED}{\reviewed{100}}

\expandafter\def\csname GW250129_035022_TIME\endcsname{\reviewed{03:50:22}}
\expandafter\def\csname GW250129_170803_TIME\endcsname{\reviewed{17:08:03}}
\expandafter\def\csname GW250131_031041_TIME\endcsname{\reviewed{03:10:41}}
\expandafter\def\csname GW250202_184902_TIME\endcsname{\reviewed{18:49:02}}
\expandafter\def\csname GW250204_052240_TIME\endcsname{\reviewed{05:22:40}}
\expandafter\def\csname GW250204_055259_TIME\endcsname{\reviewed{05:52:58}}
\expandafter\def\csname GW250205_103541_TIME\endcsname{\reviewed{10:35:41}}
\expandafter\def\csname GW250205_215215_TIME\endcsname{\reviewed{21:52:15}}
\expandafter\def\csname GW250206_212530_TIME\endcsname{\reviewed{21:25:30}}
\expandafter\def\csname GW250207_115645_TIME\endcsname{\reviewed{11:56:45}}
\expandafter\def\csname GW250207_160944_TIME\endcsname{\reviewed{16:09:44}}
\expandafter\def\csname GW250208_035106_TIME\endcsname{\reviewed{03:51:06}}
\expandafter\def\csname GW250208_112702_TIME\endcsname{\reviewed{11:27:02}}
\expandafter\def\csname GW250209_211438_TIME\endcsname{\reviewed{21:14:38}}
\expandafter\def\csname GW250210_123213_TIME\endcsname{\reviewed{12:32:13}}
\expandafter\def\csname GW250211_022546_TIME\endcsname{\reviewed{02:25:46}}
\expandafter\def\csname GW250211_043543_TIME\endcsname{\reviewed{04:35:43}}
\expandafter\def\csname GW250213_151127_TIME\endcsname{\reviewed{15:11:27}}
\expandafter\def\csname GW250226_224838_TIME\endcsname{\reviewed{22:48:38}}
\expandafter\def\csname GW250227_001245_TIME\endcsname{\reviewed{00:12:45}}
\expandafter\def\csname GW250228_013839_TIME\endcsname{\reviewed{01:38:39}}
\expandafter\def\csname GW250304_014131_TIME\endcsname{\reviewed{01:41:31}}
\expandafter\def\csname GW250304_062245_TIME\endcsname{\reviewed{06:22:45}}
\expandafter\def\csname GW250313_022623_TIME\endcsname{\reviewed{02:26:23}}
\expandafter\def\csname GW250315_015805_TIME\endcsname{\reviewed{01:58:05}}
\expandafter\def\csname GW250319_062536_TIME\endcsname{\reviewed{06:25:36}}
\expandafter\def\csname GW250319_125814_TIME\endcsname{\reviewed{12:58:14}}
\expandafter\def\csname GW250321_024326_TIME\endcsname{\reviewed{02:43:26}}
\expandafter\def\csname GW250326_015406_TIME\endcsname{\reviewed{01:54:06}}
\expandafter\def\csname GW250327_015331_TIME\endcsname{\reviewed{01:53:31}}
\expandafter\def\csname GW250328_054027_TIME\endcsname{\reviewed{05:40:27}}
\expandafter\def\csname GW250331_013448_TIME\endcsname{\reviewed{01:34:48}}
\expandafter\def\csname GW250619_203353_TIME\endcsname{\reviewed{20:33:53}}
\expandafter\def\csname GW250628_182319_TIME\endcsname{\reviewed{18:23:19}}
\expandafter\def\csname GW250629_055036_TIME\endcsname{\reviewed{05:50:36}}
\expandafter\def\csname GW250629_121304_TIME\endcsname{\reviewed{12:13:04}}
\expandafter\def\csname GW250701_203440_TIME\endcsname{\reviewed{20:34:40}}
\expandafter\def\csname GW250701_231746_TIME\endcsname{\reviewed{23:17:46}}
\expandafter\def\csname GW250702_133200_TIME\endcsname{\reviewed{13:32:00}}
\expandafter\def\csname GW250704_043048_TIME\endcsname{\reviewed{04:30:48}}
\expandafter\def\csname GW250704_132820_TIME\endcsname{\reviewed{13:28:20}}
\expandafter\def\csname GW250705_162956_TIME\endcsname{\reviewed{16:29:56}}
\expandafter\def\csname GW250711_032725_TIME\endcsname{\reviewed{03:27:25}}
\expandafter\def\csname GW250711_064646_TIME\endcsname{\reviewed{06:46:46}}
\expandafter\def\csname GW250712_142532_TIME\endcsname{\reviewed{14:25:32}}
\expandafter\def\csname GW250717_090104_TIME\endcsname{\reviewed{09:01:04}}
\expandafter\def\csname GW250725_040944_TIME\endcsname{\reviewed{04:09:44}}
\expandafter\def\csname GW250725_042050_TIME\endcsname{\reviewed{04:20:50}}
\expandafter\def\csname GW250726_082815_TIME\endcsname{\reviewed{08:28:15}}
\expandafter\def\csname GW250727_180329_TIME\endcsname{\reviewed{18:03:29}}
\expandafter\def\csname GW250727_200148_TIME\endcsname{\reviewed{20:01:48}}
\expandafter\def\csname GW250727_220426_TIME\endcsname{\reviewed{22:04:26}}
\expandafter\def\csname GW250802_202512_TIME\endcsname{\reviewed{20:25:12}}
\expandafter\def\csname GW250802_223937_TIME\endcsname{\reviewed{22:39:37}}
\expandafter\def\csname GW250804_005531_TIME\endcsname{\reviewed{00:55:31}}
\expandafter\def\csname GW250805_134908_TIME\endcsname{\reviewed{13:49:08}}
\expandafter\def\csname GW250806_074831_TIME\endcsname{\reviewed{07:48:31}}
\expandafter\def\csname GW250810_024336_TIME\endcsname{\reviewed{02:43:36}}
\expandafter\def\csname GW250810_091103_TIME\endcsname{\reviewed{09:11:03}}
\expandafter\def\csname GW250810_142357_TIME\endcsname{\reviewed{14:23:57}}
\expandafter\def\csname GW250813_021200_TIME\endcsname{\reviewed{02:12:00}}
\expandafter\def\csname GW250815_155141_TIME\endcsname{\reviewed{15:51:41}}
\expandafter\def\csname GW250816_090243_TIME\endcsname{\reviewed{09:02:43}}
\expandafter\def\csname GW250818_020858_TIME\endcsname{\reviewed{02:08:58}}
\expandafter\def\csname GW250827_012757_TIME\endcsname{\reviewed{01:27:57}}
\expandafter\def\csname GW250827_224940_TIME\endcsname{\reviewed{22:49:40}}
\expandafter\def\csname GW250830_032709_TIME\endcsname{\reviewed{03:27:09}}
\expandafter\def\csname GW250830_102418_TIME\endcsname{\reviewed{10:24:18}}
\expandafter\def\csname GW250901_185941_TIME\endcsname{\reviewed{18:59:41}}
\expandafter\def\csname GW250903_191818_TIME\endcsname{\reviewed{19:18:18}}
\expandafter\def\csname GW250904_033307_TIME\endcsname{\reviewed{03:33:07}}
\expandafter\def\csname GW250904_102208_TIME\endcsname{\reviewed{10:22:08}}
\expandafter\def\csname GW250904_134952_TIME\endcsname{\reviewed{13:49:52}}
\expandafter\def\csname GW250906_122359_TIME\endcsname{\reviewed{12:23:59}}
\expandafter\def\csname GW250908_143428_TIME\endcsname{\reviewed{14:34:28}}
\expandafter\def\csname GW250911_074639_TIME\endcsname{\reviewed{07:46:39}}
\expandafter\def\csname GW250912_064008_TIME\endcsname{\reviewed{06:40:08}}
\expandafter\def\csname GW250912_200417_TIME\endcsname{\reviewed{20:04:17}}
\expandafter\def\csname GW250917_132154_TIME\endcsname{\reviewed{13:21:54}}
\expandafter\def\csname GW250926_021111_TIME\endcsname{\reviewed{02:11:11}}
\expandafter\def\csname GW250927_152448_TIME\endcsname{\reviewed{15:24:48}}
\expandafter\def\csname GW250927_173041_TIME\endcsname{\reviewed{17:30:41}}
\expandafter\def\csname GW250929_002732_TIME\endcsname{\reviewed{00:27:32}}
\expandafter\def\csname GW250929_024108_TIME\endcsname{\reviewed{02:41:08}}
\expandafter\def\csname GW251006_233717_TIME\endcsname{\reviewed{23:37:17}}
\expandafter\def\csname GW251007_073016_TIME\endcsname{\reviewed{07:30:16}}
\expandafter\def\csname GW251013_024414_TIME\endcsname{\reviewed{02:44:14}}
\expandafter\def\csname GW251014_113323_TIME\endcsname{\reviewed{11:33:23}}
\expandafter\def\csname GW251016_125505_TIME\endcsname{\reviewed{12:55:05}}
\expandafter\def\csname GW251018_152547_TIME\endcsname{\reviewed{15:25:47}}
\expandafter\def\csname GW251021_032215_TIME\endcsname{\reviewed{03:22:15}}
\expandafter\def\csname GW251026_211605_TIME\endcsname{\reviewed{21:16:05}}
\expandafter\def\csname GW251031_185915_TIME\endcsname{\reviewed{18:59:15}}
\expandafter\def\csname GW251103_220526_TIME\endcsname{\reviewed{22:05:26}}
\expandafter\def\csname GW251105_125919_TIME\endcsname{\reviewed{12:59:19}}
\expandafter\def\csname GW251108_103243_TIME\endcsname{\reviewed{10:32:43}}
\expandafter\def\csname GW251108_173726_TIME\endcsname{\reviewed{17:37:26}}
\expandafter\def\csname GW251108_191328_TIME\endcsname{\reviewed{19:13:28}}
\expandafter\def\csname GW251110_054357_TIME\endcsname{\reviewed{05:43:57}}
\expandafter\def\csname GW251116_232221_TIME\endcsname{\reviewed{23:22:21}}
\expandafter\def\csname GW251117_213833_TIME\endcsname{\reviewed{21:38:33}}

\expandafter\def\csname GW250129_035022_DATE\endcsname{\reviewed{2025-01-29}}
\expandafter\def\csname GW250129_170803_DATE\endcsname{\reviewed{2025-01-29}}
\expandafter\def\csname GW250131_031041_DATE\endcsname{\reviewed{2025-01-31}}
\expandafter\def\csname GW250202_184902_DATE\endcsname{\reviewed{2025-02-02}}
\expandafter\def\csname GW250204_052240_DATE\endcsname{\reviewed{2025-02-04}}
\expandafter\def\csname GW250204_055259_DATE\endcsname{\reviewed{2025-02-04}}
\expandafter\def\csname GW250205_103541_DATE\endcsname{\reviewed{2025-02-05}}
\expandafter\def\csname GW250205_215215_DATE\endcsname{\reviewed{2025-02-05}}
\expandafter\def\csname GW250206_212530_DATE\endcsname{\reviewed{2025-02-06}}
\expandafter\def\csname GW250207_115645_DATE\endcsname{\reviewed{2025-02-07}}
\expandafter\def\csname GW250207_160944_DATE\endcsname{\reviewed{2025-02-07}}
\expandafter\def\csname GW250208_035106_DATE\endcsname{\reviewed{2025-02-08}}
\expandafter\def\csname GW250208_112702_DATE\endcsname{\reviewed{2025-02-08}}
\expandafter\def\csname GW250209_211438_DATE\endcsname{\reviewed{2025-02-09}}
\expandafter\def\csname GW250210_123213_DATE\endcsname{\reviewed{2025-02-10}}
\expandafter\def\csname GW250211_022546_DATE\endcsname{\reviewed{2025-02-11}}
\expandafter\def\csname GW250211_043543_DATE\endcsname{\reviewed{2025-02-11}}
\expandafter\def\csname GW250213_151127_DATE\endcsname{\reviewed{2025-02-13}}
\expandafter\def\csname GW250226_224838_DATE\endcsname{\reviewed{2025-02-26}}
\expandafter\def\csname GW250227_001245_DATE\endcsname{\reviewed{2025-02-27}}
\expandafter\def\csname GW250228_013839_DATE\endcsname{\reviewed{2025-02-28}}
\expandafter\def\csname GW250304_014131_DATE\endcsname{\reviewed{2025-03-04}}
\expandafter\def\csname GW250304_062245_DATE\endcsname{\reviewed{2025-03-04}}
\expandafter\def\csname GW250313_022623_DATE\endcsname{\reviewed{2025-03-13}}
\expandafter\def\csname GW250315_015805_DATE\endcsname{\reviewed{2025-03-15}}
\expandafter\def\csname GW250319_062536_DATE\endcsname{\reviewed{2025-03-19}}
\expandafter\def\csname GW250319_125814_DATE\endcsname{\reviewed{2025-03-19}}
\expandafter\def\csname GW250321_024326_DATE\endcsname{\reviewed{2025-03-21}}
\expandafter\def\csname GW250326_015406_DATE\endcsname{\reviewed{2025-03-26}}
\expandafter\def\csname GW250327_015331_DATE\endcsname{\reviewed{2025-03-27}}
\expandafter\def\csname GW250328_054027_DATE\endcsname{\reviewed{2025-03-28}}
\expandafter\def\csname GW250331_013448_DATE\endcsname{\reviewed{2025-03-31}}
\expandafter\def\csname GW250619_203353_DATE\endcsname{\reviewed{2025-06-19}}
\expandafter\def\csname GW250628_182319_DATE\endcsname{\reviewed{2025-06-28}}
\expandafter\def\csname GW250629_055036_DATE\endcsname{\reviewed{2025-06-29}}
\expandafter\def\csname GW250629_121304_DATE\endcsname{\reviewed{2025-06-29}}
\expandafter\def\csname GW250701_203440_DATE\endcsname{\reviewed{2025-07-01}}
\expandafter\def\csname GW250701_231746_DATE\endcsname{\reviewed{2025-07-01}}
\expandafter\def\csname GW250702_133200_DATE\endcsname{\reviewed{2025-07-02}}
\expandafter\def\csname GW250704_043048_DATE\endcsname{\reviewed{2025-07-04}}
\expandafter\def\csname GW250704_132820_DATE\endcsname{\reviewed{2025-07-04}}
\expandafter\def\csname GW250705_162956_DATE\endcsname{\reviewed{2025-07-05}}
\expandafter\def\csname GW250711_032725_DATE\endcsname{\reviewed{2025-07-11}}
\expandafter\def\csname GW250711_064646_DATE\endcsname{\reviewed{2025-07-11}}
\expandafter\def\csname GW250712_142532_DATE\endcsname{\reviewed{2025-07-12}}
\expandafter\def\csname GW250717_090104_DATE\endcsname{\reviewed{2025-07-17}}
\expandafter\def\csname GW250725_040944_DATE\endcsname{\reviewed{2025-07-25}}
\expandafter\def\csname GW250725_042050_DATE\endcsname{\reviewed{2025-07-25}}
\expandafter\def\csname GW250726_082815_DATE\endcsname{\reviewed{2025-07-26}}
\expandafter\def\csname GW250727_180329_DATE\endcsname{\reviewed{2025-07-27}}
\expandafter\def\csname GW250727_200148_DATE\endcsname{\reviewed{2025-07-27}}
\expandafter\def\csname GW250727_220426_DATE\endcsname{\reviewed{2025-07-27}}
\expandafter\def\csname GW250802_202512_DATE\endcsname{\reviewed{2025-08-02}}
\expandafter\def\csname GW250802_223937_DATE\endcsname{\reviewed{2025-08-02}}
\expandafter\def\csname GW250804_005531_DATE\endcsname{\reviewed{2025-08-04}}
\expandafter\def\csname GW250805_134908_DATE\endcsname{\reviewed{2025-08-05}}
\expandafter\def\csname GW250806_074831_DATE\endcsname{\reviewed{2025-08-06}}
\expandafter\def\csname GW250810_024336_DATE\endcsname{\reviewed{2025-08-10}}
\expandafter\def\csname GW250810_091103_DATE\endcsname{\reviewed{2025-08-10}}
\expandafter\def\csname GW250810_142357_DATE\endcsname{\reviewed{2025-08-10}}
\expandafter\def\csname GW250813_021200_DATE\endcsname{\reviewed{2025-08-13}}
\expandafter\def\csname GW250815_155141_DATE\endcsname{\reviewed{2025-08-15}}
\expandafter\def\csname GW250816_090243_DATE\endcsname{\reviewed{2025-08-16}}
\expandafter\def\csname GW250818_020858_DATE\endcsname{\reviewed{2025-08-18}}
\expandafter\def\csname GW250827_012757_DATE\endcsname{\reviewed{2025-08-27}}
\expandafter\def\csname GW250827_224940_DATE\endcsname{\reviewed{2025-08-27}}
\expandafter\def\csname GW250830_032709_DATE\endcsname{\reviewed{2025-08-30}}
\expandafter\def\csname GW250830_102418_DATE\endcsname{\reviewed{2025-08-30}}
\expandafter\def\csname GW250901_185941_DATE\endcsname{\reviewed{2025-09-01}}
\expandafter\def\csname GW250903_191818_DATE\endcsname{\reviewed{2025-09-03}}
\expandafter\def\csname GW250904_033307_DATE\endcsname{\reviewed{2025-09-04}}
\expandafter\def\csname GW250904_102208_DATE\endcsname{\reviewed{2025-09-04}}
\expandafter\def\csname GW250904_134952_DATE\endcsname{\reviewed{2025-09-04}}
\expandafter\def\csname GW250906_122359_DATE\endcsname{\reviewed{2025-09-06}}
\expandafter\def\csname GW250908_143428_DATE\endcsname{\reviewed{2025-09-08}}
\expandafter\def\csname GW250911_074639_DATE\endcsname{\reviewed{2025-09-11}}
\expandafter\def\csname GW250912_064008_DATE\endcsname{\reviewed{2025-09-12}}
\expandafter\def\csname GW250912_200417_DATE\endcsname{\reviewed{2025-09-12}}
\expandafter\def\csname GW250917_132154_DATE\endcsname{\reviewed{2025-09-17}}
\expandafter\def\csname GW250926_021111_DATE\endcsname{\reviewed{2025-09-26}}
\expandafter\def\csname GW250927_152448_DATE\endcsname{\reviewed{2025-09-27}}
\expandafter\def\csname GW250927_173041_DATE\endcsname{\reviewed{2025-09-27}}
\expandafter\def\csname GW250929_002732_DATE\endcsname{\reviewed{2025-09-29}}
\expandafter\def\csname GW250929_024108_DATE\endcsname{\reviewed{2025-09-29}}
\expandafter\def\csname GW251006_233717_DATE\endcsname{\reviewed{2025-10-06}}
\expandafter\def\csname GW251007_073016_DATE\endcsname{\reviewed{2025-10-07}}
\expandafter\def\csname GW251013_024414_DATE\endcsname{\reviewed{2025-10-13}}
\expandafter\def\csname GW251014_113323_DATE\endcsname{\reviewed{2025-10-14}}
\expandafter\def\csname GW251016_125505_DATE\endcsname{\reviewed{2025-10-16}}
\expandafter\def\csname GW251018_152547_DATE\endcsname{\reviewed{2025-10-18}}
\expandafter\def\csname GW251021_032215_DATE\endcsname{\reviewed{2025-10-21}}
\expandafter\def\csname GW251026_211605_DATE\endcsname{\reviewed{2025-10-26}}
\expandafter\def\csname GW251031_185915_DATE\endcsname{\reviewed{2025-10-31}}
\expandafter\def\csname GW251103_220526_DATE\endcsname{\reviewed{2025-11-03}}
\expandafter\def\csname GW251105_125919_DATE\endcsname{\reviewed{2025-11-05}}
\expandafter\def\csname GW251108_103243_DATE\endcsname{\reviewed{2025-11-08}}
\expandafter\def\csname GW251108_173726_DATE\endcsname{\reviewed{2025-11-08}}
\expandafter\def\csname GW251108_191328_DATE\endcsname{\reviewed{2025-11-08}}
\expandafter\def\csname GW251110_054357_DATE\endcsname{\reviewed{2025-11-10}}
\expandafter\def\csname GW251116_232221_DATE\endcsname{\reviewed{2025-11-16}}
\expandafter\def\csname GW251117_213833_DATE\endcsname{\reviewed{2025-11-17}}

\expandafter\def\csname GW250129_035022_PUBLIC\endcsname{\reviewed{True}}
\expandafter\def\csname GW250129_170803_PUBLIC\endcsname{\reviewed{True}}
\expandafter\def\csname GW250131_031041_PUBLIC\endcsname{\reviewed{True}}
\expandafter\def\csname GW250202_184902_PUBLIC\endcsname{\reviewed{True}}
\expandafter\def\csname GW250204_052240_PUBLIC\endcsname{\reviewed{True}}
\expandafter\def\csname GW250204_055259_PUBLIC\endcsname{\reviewed{True}}
\expandafter\def\csname GW250205_103541_PUBLIC\endcsname{\reviewed{True}}
\expandafter\def\csname GW250205_215215_PUBLIC\endcsname{\reviewed{True}}
\expandafter\def\csname GW250206_212530_PUBLIC\endcsname{\reviewed{True}}
\expandafter\def\csname GW250207_115645_PUBLIC\endcsname{\reviewed{True}}
\expandafter\def\csname GW250207_160944_PUBLIC\endcsname{\reviewed{True}}
\expandafter\def\csname GW250208_035106_PUBLIC\endcsname{\reviewed{True}}
\expandafter\def\csname GW250208_112702_PUBLIC\endcsname{\reviewed{True}}
\expandafter\def\csname GW250209_211438_PUBLIC\endcsname{\reviewed{True}}
\expandafter\def\csname GW250210_123213_PUBLIC\endcsname{\reviewed{False}}
\expandafter\def\csname GW250211_022546_PUBLIC\endcsname{\reviewed{True}}
\expandafter\def\csname GW250211_043543_PUBLIC\endcsname{\reviewed{True}}
\expandafter\def\csname GW250213_151127_PUBLIC\endcsname{\reviewed{False}}
\expandafter\def\csname GW250226_224838_PUBLIC\endcsname{\reviewed{True}}
\expandafter\def\csname GW250227_001245_PUBLIC\endcsname{\reviewed{True}}
\expandafter\def\csname GW250228_013839_PUBLIC\endcsname{\reviewed{True}}
\expandafter\def\csname GW250304_014131_PUBLIC\endcsname{\reviewed{True}}
\expandafter\def\csname GW250304_062245_PUBLIC\endcsname{\reviewed{True}}
\expandafter\def\csname GW250313_022623_PUBLIC\endcsname{\reviewed{True}}
\expandafter\def\csname GW250315_015805_PUBLIC\endcsname{\reviewed{True}}
\expandafter\def\csname GW250319_062536_PUBLIC\endcsname{\reviewed{True}}
\expandafter\def\csname GW250319_125814_PUBLIC\endcsname{\reviewed{True}}
\expandafter\def\csname GW250321_024326_PUBLIC\endcsname{\reviewed{True}}
\expandafter\def\csname GW250326_015406_PUBLIC\endcsname{\reviewed{True}}
\expandafter\def\csname GW250327_015331_PUBLIC\endcsname{\reviewed{True}}
\expandafter\def\csname GW250328_054027_PUBLIC\endcsname{\reviewed{True}}
\expandafter\def\csname GW250331_013448_PUBLIC\endcsname{\reviewed{True}}
\expandafter\def\csname GW250619_203353_PUBLIC\endcsname{\reviewed{True}}
\expandafter\def\csname GW250628_182319_PUBLIC\endcsname{\reviewed{True}}
\expandafter\def\csname GW250629_055036_PUBLIC\endcsname{\reviewed{True}}
\expandafter\def\csname GW250629_121304_PUBLIC\endcsname{\reviewed{True}}
\expandafter\def\csname GW250701_203440_PUBLIC\endcsname{\reviewed{True}}
\expandafter\def\csname GW250701_231746_PUBLIC\endcsname{\reviewed{True}}
\expandafter\def\csname GW250702_133200_PUBLIC\endcsname{\reviewed{True}}
\expandafter\def\csname GW250704_043048_PUBLIC\endcsname{\reviewed{True}}
\expandafter\def\csname GW250704_132820_PUBLIC\endcsname{\reviewed{True}}
\expandafter\def\csname GW250705_162956_PUBLIC\endcsname{\reviewed{True}}
\expandafter\def\csname GW250711_032725_PUBLIC\endcsname{\reviewed{True}}
\expandafter\def\csname GW250711_064646_PUBLIC\endcsname{\reviewed{True}}
\expandafter\def\csname GW250712_142532_PUBLIC\endcsname{\reviewed{True}}
\expandafter\def\csname GW250717_090104_PUBLIC\endcsname{\reviewed{True}}
\expandafter\def\csname GW250725_040944_PUBLIC\endcsname{\reviewed{True}}
\expandafter\def\csname GW250725_042050_PUBLIC\endcsname{\reviewed{True}}
\expandafter\def\csname GW250726_082815_PUBLIC\endcsname{\reviewed{True}}
\expandafter\def\csname GW250727_180329_PUBLIC\endcsname{\reviewed{True}}
\expandafter\def\csname GW250727_200148_PUBLIC\endcsname{\reviewed{True}}
\expandafter\def\csname GW250727_220426_PUBLIC\endcsname{\reviewed{True}}
\expandafter\def\csname GW250802_202512_PUBLIC\endcsname{\reviewed{True}}
\expandafter\def\csname GW250802_223937_PUBLIC\endcsname{\reviewed{True}}
\expandafter\def\csname GW250804_005531_PUBLIC\endcsname{\reviewed{True}}
\expandafter\def\csname GW250805_134908_PUBLIC\endcsname{\reviewed{True}}
\expandafter\def\csname GW250806_074831_PUBLIC\endcsname{\reviewed{True}}
\expandafter\def\csname GW250810_024336_PUBLIC\endcsname{\reviewed{True}}
\expandafter\def\csname GW250810_091103_PUBLIC\endcsname{\reviewed{False}}
\expandafter\def\csname GW250810_142357_PUBLIC\endcsname{\reviewed{True}}
\expandafter\def\csname GW250813_021200_PUBLIC\endcsname{\reviewed{True}}
\expandafter\def\csname GW250815_155141_PUBLIC\endcsname{\reviewed{True}}
\expandafter\def\csname GW250816_090243_PUBLIC\endcsname{\reviewed{False}}
\expandafter\def\csname GW250818_020858_PUBLIC\endcsname{\reviewed{True}}
\expandafter\def\csname GW250827_012757_PUBLIC\endcsname{\reviewed{True}}
\expandafter\def\csname GW250827_224940_PUBLIC\endcsname{\reviewed{True}}
\expandafter\def\csname GW250830_032709_PUBLIC\endcsname{\reviewed{True}}
\expandafter\def\csname GW250830_102418_PUBLIC\endcsname{\reviewed{True}}
\expandafter\def\csname GW250901_185941_PUBLIC\endcsname{\reviewed{True}}
\expandafter\def\csname GW250903_191818_PUBLIC\endcsname{\reviewed{True}}
\expandafter\def\csname GW250904_033307_PUBLIC\endcsname{\reviewed{True}}
\expandafter\def\csname GW250904_102208_PUBLIC\endcsname{\reviewed{True}}
\expandafter\def\csname GW250904_134952_PUBLIC\endcsname{\reviewed{True}}
\expandafter\def\csname GW250906_122359_PUBLIC\endcsname{\reviewed{True}}
\expandafter\def\csname GW250908_143428_PUBLIC\endcsname{\reviewed{True}}
\expandafter\def\csname GW250911_074639_PUBLIC\endcsname{\reviewed{True}}
\expandafter\def\csname GW250912_064008_PUBLIC\endcsname{\reviewed{True}}
\expandafter\def\csname GW250912_200417_PUBLIC\endcsname{\reviewed{True}}
\expandafter\def\csname GW250917_132154_PUBLIC\endcsname{\reviewed{True}}
\expandafter\def\csname GW250926_021111_PUBLIC\endcsname{\reviewed{True}}
\expandafter\def\csname GW250927_152448_PUBLIC\endcsname{\reviewed{True}}
\expandafter\def\csname GW250927_173041_PUBLIC\endcsname{\reviewed{True}}
\expandafter\def\csname GW250929_002732_PUBLIC\endcsname{\reviewed{True}}
\expandafter\def\csname GW250929_024108_PUBLIC\endcsname{\reviewed{True}}
\expandafter\def\csname GW251006_233717_PUBLIC\endcsname{\reviewed{True}}
\expandafter\def\csname GW251007_073016_PUBLIC\endcsname{\reviewed{True}}
\expandafter\def\csname GW251013_024414_PUBLIC\endcsname{\reviewed{True}}
\expandafter\def\csname GW251014_113323_PUBLIC\endcsname{\reviewed{True}}
\expandafter\def\csname GW251016_125505_PUBLIC\endcsname{\reviewed{True}}
\expandafter\def\csname GW251018_152547_PUBLIC\endcsname{\reviewed{True}}
\expandafter\def\csname GW251021_032215_PUBLIC\endcsname{\reviewed{True}}
\expandafter\def\csname GW251026_211605_PUBLIC\endcsname{\reviewed{True}}
\expandafter\def\csname GW251031_185915_PUBLIC\endcsname{\reviewed{True}}
\expandafter\def\csname GW251103_220526_PUBLIC\endcsname{\reviewed{True}}
\expandafter\def\csname GW251105_125919_PUBLIC\endcsname{\reviewed{True}}
\expandafter\def\csname GW251108_103243_PUBLIC\endcsname{\reviewed{True}}
\expandafter\def\csname GW251108_173726_PUBLIC\endcsname{\reviewed{True}}
\expandafter\def\csname GW251108_191328_PUBLIC\endcsname{\reviewed{True}}
\expandafter\def\csname GW251110_054357_PUBLIC\endcsname{\reviewed{True}}
\expandafter\def\csname GW251116_232221_PUBLIC\endcsname{\reviewed{True}}
\expandafter\def\csname GW251117_213833_PUBLIC\endcsname{\reviewed{True}}

\expandafter\def\csname GW250129_035022_INSTRUMENTS\endcsname{\reviewed{HL}}
\expandafter\def\csname GW250129_170803_INSTRUMENTS\endcsname{\reviewed{HLV}}
\expandafter\def\csname GW250131_031041_INSTRUMENTS\endcsname{\reviewed{HLV}}
\expandafter\def\csname GW250202_184902_INSTRUMENTS\endcsname{\reviewed{HL}}
\expandafter\def\csname GW250204_052240_INSTRUMENTS\endcsname{\reviewed{HLV}}
\expandafter\def\csname GW250204_055259_INSTRUMENTS\endcsname{\reviewed{HLV}}
\expandafter\def\csname GW250205_103541_INSTRUMENTS\endcsname{\reviewed{HLV}}
\expandafter\def\csname GW250205_215215_INSTRUMENTS\endcsname{\reviewed{HL}}
\expandafter\def\csname GW250206_212530_INSTRUMENTS\endcsname{\reviewed{HL}}
\expandafter\def\csname GW250207_115645_INSTRUMENTS\endcsname{\reviewed{LV}}
\expandafter\def\csname GW250207_160944_INSTRUMENTS\endcsname{\reviewed{HLV}}
\expandafter\def\csname GW250208_035106_INSTRUMENTS\endcsname{\reviewed{HLV}}
\expandafter\def\csname GW250208_112702_INSTRUMENTS\endcsname{\reviewed{HLV}}
\expandafter\def\csname GW250209_211438_INSTRUMENTS\endcsname{\reviewed{HLV}}
\expandafter\def\csname GW250210_123213_INSTRUMENTS\endcsname{\reviewed{HL}}
\expandafter\def\csname GW250211_022546_INSTRUMENTS\endcsname{\reviewed{HLV}}
\expandafter\def\csname GW250211_043543_INSTRUMENTS\endcsname{\reviewed{HLV}}
\expandafter\def\csname GW250213_151127_INSTRUMENTS\endcsname{\reviewed{HLV}}
\expandafter\def\csname GW250226_224838_INSTRUMENTS\endcsname{\reviewed{HL}}
\expandafter\def\csname GW250227_001245_INSTRUMENTS\endcsname{\reviewed{HLV}}
\expandafter\def\csname GW250228_013839_INSTRUMENTS\endcsname{\reviewed{HLV}}
\expandafter\def\csname GW250304_014131_INSTRUMENTS\endcsname{\reviewed{HLV}}
\expandafter\def\csname GW250304_062245_INSTRUMENTS\endcsname{\reviewed{HLV}}
\expandafter\def\csname GW250313_022623_INSTRUMENTS\endcsname{\reviewed{HLV}}
\expandafter\def\csname GW250315_015805_INSTRUMENTS\endcsname{\reviewed{HLV}}
\expandafter\def\csname GW250319_062536_INSTRUMENTS\endcsname{\reviewed{HLV}}
\expandafter\def\csname GW250319_125814_INSTRUMENTS\endcsname{\reviewed{HLV}}
\expandafter\def\csname GW250321_024326_INSTRUMENTS\endcsname{\reviewed{HLV}}
\expandafter\def\csname GW250326_015406_INSTRUMENTS\endcsname{\reviewed{HLV}}
\expandafter\def\csname GW250327_015331_INSTRUMENTS\endcsname{\reviewed{HLV}}
\expandafter\def\csname GW250328_054027_INSTRUMENTS\endcsname{\reviewed{HLV}}
\expandafter\def\csname GW250331_013448_INSTRUMENTS\endcsname{\reviewed{HLV}}
\expandafter\def\csname GW250619_203353_INSTRUMENTS\endcsname{\reviewed{LV}}
\expandafter\def\csname GW250628_182319_INSTRUMENTS\endcsname{\reviewed{HLV}}
\expandafter\def\csname GW250629_055036_INSTRUMENTS\endcsname{\reviewed{HLV}}
\expandafter\def\csname GW250629_121304_INSTRUMENTS\endcsname{\reviewed{HL}}
\expandafter\def\csname GW250701_203440_INSTRUMENTS\endcsname{\reviewed{L}}
\expandafter\def\csname GW250701_231746_INSTRUMENTS\endcsname{\reviewed{L}}
\expandafter\def\csname GW250702_133200_INSTRUMENTS\endcsname{\reviewed{HL}}
\expandafter\def\csname GW250704_043048_INSTRUMENTS\endcsname{\reviewed{HLV}}
\expandafter\def\csname GW250704_132820_INSTRUMENTS\endcsname{\reviewed{HLV}}
\expandafter\def\csname GW250705_162956_INSTRUMENTS\endcsname{\reviewed{HLV}}
\expandafter\def\csname GW250711_032725_INSTRUMENTS\endcsname{\reviewed{HLV}}
\expandafter\def\csname GW250711_064646_INSTRUMENTS\endcsname{\reviewed{HL}}
\expandafter\def\csname GW250712_142532_INSTRUMENTS\endcsname{\reviewed{HLV}}
\expandafter\def\csname GW250717_090104_INSTRUMENTS\endcsname{\reviewed{HL}}
\expandafter\def\csname GW250725_040944_INSTRUMENTS\endcsname{\reviewed{HLV}}
\expandafter\def\csname GW250725_042050_INSTRUMENTS\endcsname{\reviewed{HLV}}
\expandafter\def\csname GW250726_082815_INSTRUMENTS\endcsname{\reviewed{HLV}}
\expandafter\def\csname GW250727_180329_INSTRUMENTS\endcsname{\reviewed{HLV}}
\expandafter\def\csname GW250727_200148_INSTRUMENTS\endcsname{\reviewed{HLV}}
\expandafter\def\csname GW250727_220426_INSTRUMENTS\endcsname{\reviewed{HLV}}
\expandafter\def\csname GW250802_202512_INSTRUMENTS\endcsname{\reviewed{HL}}
\expandafter\def\csname GW250802_223937_INSTRUMENTS\endcsname{\reviewed{HLV}}
\expandafter\def\csname GW250804_005531_INSTRUMENTS\endcsname{\reviewed{HLV}}
\expandafter\def\csname GW250805_134908_INSTRUMENTS\endcsname{\reviewed{HLV}}
\expandafter\def\csname GW250806_074831_INSTRUMENTS\endcsname{\reviewed{HV}}
\expandafter\def\csname GW250810_024336_INSTRUMENTS\endcsname{\reviewed{HLV}}
\expandafter\def\csname GW250810_091103_INSTRUMENTS\endcsname{\reviewed{V}}
\expandafter\def\csname GW250810_142357_INSTRUMENTS\endcsname{\reviewed{HV}}
\expandafter\def\csname GW250813_021200_INSTRUMENTS\endcsname{\reviewed{HLV}}
\expandafter\def\csname GW250815_155141_INSTRUMENTS\endcsname{\reviewed{HLV}}
\expandafter\def\csname GW250816_090243_INSTRUMENTS\endcsname{\reviewed{L}}
\expandafter\def\csname GW250818_020858_INSTRUMENTS\endcsname{\reviewed{HLV}}
\expandafter\def\csname GW250827_012757_INSTRUMENTS\endcsname{\reviewed{HLV}}
\expandafter\def\csname GW250827_224940_INSTRUMENTS\endcsname{\reviewed{HLV}}
\expandafter\def\csname GW250830_032709_INSTRUMENTS\endcsname{\reviewed{HL}}
\expandafter\def\csname GW250830_102418_INSTRUMENTS\endcsname{\reviewed{HLV}}
\expandafter\def\csname GW250901_185941_INSTRUMENTS\endcsname{\reviewed{HLV}}
\expandafter\def\csname GW250903_191818_INSTRUMENTS\endcsname{\reviewed{HLV}}
\expandafter\def\csname GW250904_033307_INSTRUMENTS\endcsname{\reviewed{HLV}}
\expandafter\def\csname GW250904_102208_INSTRUMENTS\endcsname{\reviewed{HLV}}
\expandafter\def\csname GW250904_134952_INSTRUMENTS\endcsname{\reviewed{HL}}
\expandafter\def\csname GW250906_122359_INSTRUMENTS\endcsname{\reviewed{HLV}}
\expandafter\def\csname GW250908_143428_INSTRUMENTS\endcsname{\reviewed{HV}}
\expandafter\def\csname GW250911_074639_INSTRUMENTS\endcsname{\reviewed{HL}}
\expandafter\def\csname GW250912_064008_INSTRUMENTS\endcsname{\reviewed{LV}}
\expandafter\def\csname GW250912_200417_INSTRUMENTS\endcsname{\reviewed{LV}}
\expandafter\def\csname GW250917_132154_INSTRUMENTS\endcsname{\reviewed{HV}}
\expandafter\def\csname GW250926_021111_INSTRUMENTS\endcsname{\reviewed{HLV}}
\expandafter\def\csname GW250927_152448_INSTRUMENTS\endcsname{\reviewed{HLV}}
\expandafter\def\csname GW250927_173041_INSTRUMENTS\endcsname{\reviewed{HLV}}
\expandafter\def\csname GW250929_002732_INSTRUMENTS\endcsname{\reviewed{HLV}}
\expandafter\def\csname GW250929_024108_INSTRUMENTS\endcsname{\reviewed{HL}}
\expandafter\def\csname GW251006_233717_INSTRUMENTS\endcsname{\reviewed{HLV}}
\expandafter\def\csname GW251007_073016_INSTRUMENTS\endcsname{\reviewed{HL}}
\expandafter\def\csname GW251013_024414_INSTRUMENTS\endcsname{\reviewed{HLV}}
\expandafter\def\csname GW251014_113323_INSTRUMENTS\endcsname{\reviewed{HL}}
\expandafter\def\csname GW251016_125505_INSTRUMENTS\endcsname{\reviewed{HL}}
\expandafter\def\csname GW251018_152547_INSTRUMENTS\endcsname{\reviewed{HLV}}
\expandafter\def\csname GW251021_032215_INSTRUMENTS\endcsname{\reviewed{HL}}
\expandafter\def\csname GW251026_211605_INSTRUMENTS\endcsname{\reviewed{HL}}
\expandafter\def\csname GW251031_185915_INSTRUMENTS\endcsname{\reviewed{HLV}}
\expandafter\def\csname GW251103_220526_INSTRUMENTS\endcsname{\reviewed{HLV}}
\expandafter\def\csname GW251105_125919_INSTRUMENTS\endcsname{\reviewed{HLV}}
\expandafter\def\csname GW251108_103243_INSTRUMENTS\endcsname{\reviewed{HLV}}
\expandafter\def\csname GW251108_173726_INSTRUMENTS\endcsname{\reviewed{HLV}}
\expandafter\def\csname GW251108_191328_INSTRUMENTS\endcsname{\reviewed{HLV}}
\expandafter\def\csname GW251110_054357_INSTRUMENTS\endcsname{\reviewed{HLV}}
\expandafter\def\csname GW251116_232221_INSTRUMENTS\endcsname{\reviewed{HL}}
\expandafter\def\csname GW251117_213833_INSTRUMENTS\endcsname{\reviewed{HL}}
\newcommand{\INSTRUMENTS}[1]{\csname #1_INSTRUMENTS\endcsname}

\expandafter\def\csname GW250129_035022_PARTINSTRUMENTS\endcsname{\reviewed{HL}}
\expandafter\def\csname GW250129_170803_PARTINSTRUMENTS\endcsname{\reviewed{HL}}
\expandafter\def\csname GW250131_031041_PARTINSTRUMENTS\endcsname{\reviewed{HL}}
\expandafter\def\csname GW250202_184902_PARTINSTRUMENTS\endcsname{\reviewed{HL}}
\expandafter\def\csname GW250204_052240_PARTINSTRUMENTS\endcsname{\reviewed{HLV}}
\expandafter\def\csname GW250204_055259_PARTINSTRUMENTS\endcsname{\reviewed{HLV}}
\expandafter\def\csname GW250205_103541_PARTINSTRUMENTS\endcsname{\reviewed{HLV}}
\expandafter\def\csname GW250205_215215_PARTINSTRUMENTS\endcsname{\reviewed{HL}}
\expandafter\def\csname GW250206_212530_PARTINSTRUMENTS\endcsname{\reviewed{HL}}
\expandafter\def\csname GW250207_115645_PARTINSTRUMENTS\endcsname{\reviewed{LV}}
\expandafter\def\csname GW250207_160944_PARTINSTRUMENTS\endcsname{\reviewed{HLV}}
\expandafter\def\csname GW250208_035106_PARTINSTRUMENTS\endcsname{\reviewed{HLV}}
\expandafter\def\csname GW250208_112702_PARTINSTRUMENTS\endcsname{\reviewed{HLV}}
\expandafter\def\csname GW250209_211438_PARTINSTRUMENTS\endcsname{\reviewed{HLV}}
\expandafter\def\csname GW250210_123213_PARTINSTRUMENTS\endcsname{\reviewed{HL}}
\expandafter\def\csname GW250211_022546_PARTINSTRUMENTS\endcsname{\reviewed{HLV}}
\expandafter\def\csname GW250211_043543_PARTINSTRUMENTS\endcsname{\reviewed{HLV}}
\expandafter\def\csname GW250213_151127_PARTINSTRUMENTS\endcsname{\reviewed{HLV}}
\expandafter\def\csname GW250226_224838_PARTINSTRUMENTS\endcsname{\reviewed{HL}}
\expandafter\def\csname GW250227_001245_PARTINSTRUMENTS\endcsname{\reviewed{HLV}}
\expandafter\def\csname GW250228_013839_PARTINSTRUMENTS\endcsname{\reviewed{HL}}
\expandafter\def\csname GW250304_014131_PARTINSTRUMENTS\endcsname{\reviewed{HLV}}
\expandafter\def\csname GW250304_062245_PARTINSTRUMENTS\endcsname{\reviewed{HLV}}
\expandafter\def\csname GW250313_022623_PARTINSTRUMENTS\endcsname{\reviewed{HL}}
\expandafter\def\csname GW250315_015805_PARTINSTRUMENTS\endcsname{\reviewed{HL}}
\expandafter\def\csname GW250319_062536_PARTINSTRUMENTS\endcsname{\reviewed{HLV}}
\expandafter\def\csname GW250319_125814_PARTINSTRUMENTS\endcsname{\reviewed{HLV}}
\expandafter\def\csname GW250321_024326_PARTINSTRUMENTS\endcsname{\reviewed{HLV}}
\expandafter\def\csname GW250326_015406_PARTINSTRUMENTS\endcsname{\reviewed{HLV}}
\expandafter\def\csname GW250327_015331_PARTINSTRUMENTS\endcsname{\reviewed{HLV}}
\expandafter\def\csname GW250328_054027_PARTINSTRUMENTS\endcsname{\reviewed{HLV}}
\expandafter\def\csname GW250331_013448_PARTINSTRUMENTS\endcsname{\reviewed{HLV}}
\expandafter\def\csname GW250619_203353_PARTINSTRUMENTS\endcsname{\reviewed{LV}}
\expandafter\def\csname GW250628_182319_PARTINSTRUMENTS\endcsname{\reviewed{HLV}}
\expandafter\def\csname GW250629_055036_PARTINSTRUMENTS\endcsname{\reviewed{HLV}}
\expandafter\def\csname GW250629_121304_PARTINSTRUMENTS\endcsname{\reviewed{HL}}
\expandafter\def\csname GW250701_203440_PARTINSTRUMENTS\endcsname{\reviewed{L}}
\expandafter\def\csname GW250701_231746_PARTINSTRUMENTS\endcsname{\reviewed{L}}
\expandafter\def\csname GW250702_133200_PARTINSTRUMENTS\endcsname{\reviewed{HL}}
\expandafter\def\csname GW250704_043048_PARTINSTRUMENTS\endcsname{\reviewed{HLV}}
\expandafter\def\csname GW250704_132820_PARTINSTRUMENTS\endcsname{\reviewed{HLV}}
\expandafter\def\csname GW250705_162956_PARTINSTRUMENTS\endcsname{\reviewed{HLV}}
\expandafter\def\csname GW250711_032725_PARTINSTRUMENTS\endcsname{\reviewed{HLV}}
\expandafter\def\csname GW250711_064646_PARTINSTRUMENTS\endcsname{\reviewed{HL}}
\expandafter\def\csname GW250712_142532_PARTINSTRUMENTS\endcsname{\reviewed{HLV}}
\expandafter\def\csname GW250717_090104_PARTINSTRUMENTS\endcsname{\reviewed{HL}}
\expandafter\def\csname GW250725_040944_PARTINSTRUMENTS\endcsname{\reviewed{HLV}}
\expandafter\def\csname GW250725_042050_PARTINSTRUMENTS\endcsname{\reviewed{HLV}}
\expandafter\def\csname GW250726_082815_PARTINSTRUMENTS\endcsname{\reviewed{HLV}}
\expandafter\def\csname GW250727_180329_PARTINSTRUMENTS\endcsname{\reviewed{HLV}}
\expandafter\def\csname GW250727_200148_PARTINSTRUMENTS\endcsname{\reviewed{HLV}}
\expandafter\def\csname GW250727_220426_PARTINSTRUMENTS\endcsname{\reviewed{HLV}}
\expandafter\def\csname GW250802_202512_PARTINSTRUMENTS\endcsname{\reviewed{HL}}
\expandafter\def\csname GW250802_223937_PARTINSTRUMENTS\endcsname{\reviewed{HLV}}
\expandafter\def\csname GW250804_005531_PARTINSTRUMENTS\endcsname{\reviewed{HL}}
\expandafter\def\csname GW250805_134908_PARTINSTRUMENTS\endcsname{\reviewed{HLV}}
\expandafter\def\csname GW250806_074831_PARTINSTRUMENTS\endcsname{\reviewed{HV}}
\expandafter\def\csname GW250810_024336_PARTINSTRUMENTS\endcsname{\reviewed{HLV}}
\expandafter\def\csname GW250810_091103_PARTINSTRUMENTS\endcsname{\reviewed{V}}
\expandafter\def\csname GW250810_142357_PARTINSTRUMENTS\endcsname{\reviewed{HV}}
\expandafter\def\csname GW250813_021200_PARTINSTRUMENTS\endcsname{\reviewed{HLV}}
\expandafter\def\csname GW250815_155141_PARTINSTRUMENTS\endcsname{\reviewed{HL}}
\expandafter\def\csname GW250816_090243_PARTINSTRUMENTS\endcsname{\reviewed{L}}
\expandafter\def\csname GW250818_020858_PARTINSTRUMENTS\endcsname{\reviewed{HLV}}
\expandafter\def\csname GW250827_012757_PARTINSTRUMENTS\endcsname{\reviewed{HLV}}
\expandafter\def\csname GW250827_224940_PARTINSTRUMENTS\endcsname{\reviewed{HLV}}
\expandafter\def\csname GW250830_032709_PARTINSTRUMENTS\endcsname{\reviewed{HL}}
\expandafter\def\csname GW250830_102418_PARTINSTRUMENTS\endcsname{\reviewed{HLV}}
\expandafter\def\csname GW250901_185941_PARTINSTRUMENTS\endcsname{\reviewed{HLV}}
\expandafter\def\csname GW250903_191818_PARTINSTRUMENTS\endcsname{\reviewed{HLV}}
\expandafter\def\csname GW250904_033307_PARTINSTRUMENTS\endcsname{\reviewed{HLV}}
\expandafter\def\csname GW250904_102208_PARTINSTRUMENTS\endcsname{\reviewed{HLV}}
\expandafter\def\csname GW250904_134952_PARTINSTRUMENTS\endcsname{\reviewed{HL}}
\expandafter\def\csname GW250906_122359_PARTINSTRUMENTS\endcsname{\reviewed{HLV}}
\expandafter\def\csname GW250908_143428_PARTINSTRUMENTS\endcsname{\reviewed{HV}}
\expandafter\def\csname GW250911_074639_PARTINSTRUMENTS\endcsname{\reviewed{HL}}
\expandafter\def\csname GW250912_064008_PARTINSTRUMENTS\endcsname{\reviewed{LV}}
\expandafter\def\csname GW250912_200417_PARTINSTRUMENTS\endcsname{\reviewed{LV}}
\expandafter\def\csname GW250917_132154_PARTINSTRUMENTS\endcsname{\reviewed{HV}}
\expandafter\def\csname GW250926_021111_PARTINSTRUMENTS\endcsname{\reviewed{HLV}}
\expandafter\def\csname GW250927_152448_PARTINSTRUMENTS\endcsname{\reviewed{HLV}}
\expandafter\def\csname GW250927_173041_PARTINSTRUMENTS\endcsname{\reviewed{HLV}}
\expandafter\def\csname GW250929_002732_PARTINSTRUMENTS\endcsname{\reviewed{HLV}}
\expandafter\def\csname GW250929_024108_PARTINSTRUMENTS\endcsname{\reviewed{HL}}
\expandafter\def\csname GW251006_233717_PARTINSTRUMENTS\endcsname{\reviewed{HLV}}
\expandafter\def\csname GW251007_073016_PARTINSTRUMENTS\endcsname{\reviewed{HL}}
\expandafter\def\csname GW251013_024414_PARTINSTRUMENTS\endcsname{\reviewed{HLV}}
\expandafter\def\csname GW251014_113323_PARTINSTRUMENTS\endcsname{\reviewed{HL}}
\expandafter\def\csname GW251016_125505_PARTINSTRUMENTS\endcsname{\reviewed{HL}}
\expandafter\def\csname GW251018_152547_PARTINSTRUMENTS\endcsname{\reviewed{HLV}}
\expandafter\def\csname GW251021_032215_PARTINSTRUMENTS\endcsname{\reviewed{HL}}
\expandafter\def\csname GW251026_211605_PARTINSTRUMENTS\endcsname{\reviewed{HL}}
\expandafter\def\csname GW251031_185915_PARTINSTRUMENTS\endcsname{\reviewed{HLV}}
\expandafter\def\csname GW251103_220526_PARTINSTRUMENTS\endcsname{\reviewed{HLV}}
\expandafter\def\csname GW251105_125919_PARTINSTRUMENTS\endcsname{\reviewed{HLV}}
\expandafter\def\csname GW251108_103243_PARTINSTRUMENTS\endcsname{\reviewed{HLV}}
\expandafter\def\csname GW251108_173726_PARTINSTRUMENTS\endcsname{\reviewed{HL}}
\expandafter\def\csname GW251108_191328_PARTINSTRUMENTS\endcsname{\reviewed{HLV}}
\expandafter\def\csname GW251110_054357_PARTINSTRUMENTS\endcsname{\reviewed{HLV}}
\expandafter\def\csname GW251116_232221_PARTINSTRUMENTS\endcsname{\reviewed{HL}}
\expandafter\def\csname GW251117_213833_PARTINSTRUMENTS\endcsname{\reviewed{HL}}

\expandafter\def\csname GW250129_035022_OBSERVINGINSTRUMENTS\endcsname{\reviewed{HL}}
\expandafter\def\csname GW250129_170803_OBSERVINGINSTRUMENTS\endcsname{\reviewed{HLV}}
\expandafter\def\csname GW250131_031041_OBSERVINGINSTRUMENTS\endcsname{\reviewed{HLV}}
\expandafter\def\csname GW250202_184902_OBSERVINGINSTRUMENTS\endcsname{\reviewed{HL}}
\expandafter\def\csname GW250204_052240_OBSERVINGINSTRUMENTS\endcsname{\reviewed{HLV}}
\expandafter\def\csname GW250204_055259_OBSERVINGINSTRUMENTS\endcsname{\reviewed{HLV}}
\expandafter\def\csname GW250205_103541_OBSERVINGINSTRUMENTS\endcsname{\reviewed{HLV}}
\expandafter\def\csname GW250205_215215_OBSERVINGINSTRUMENTS\endcsname{\reviewed{HL}}
\expandafter\def\csname GW250206_212530_OBSERVINGINSTRUMENTS\endcsname{\reviewed{HL}}
\expandafter\def\csname GW250207_115645_OBSERVINGINSTRUMENTS\endcsname{\reviewed{LV}}
\expandafter\def\csname GW250207_160944_OBSERVINGINSTRUMENTS\endcsname{\reviewed{HLV}}
\expandafter\def\csname GW250208_035106_OBSERVINGINSTRUMENTS\endcsname{\reviewed{HLV}}
\expandafter\def\csname GW250208_112702_OBSERVINGINSTRUMENTS\endcsname{\reviewed{HLV}}
\expandafter\def\csname GW250209_211438_OBSERVINGINSTRUMENTS\endcsname{\reviewed{HLV}}
\expandafter\def\csname GW250210_123213_OBSERVINGINSTRUMENTS\endcsname{\reviewed{HLV}}
\expandafter\def\csname GW250211_022546_OBSERVINGINSTRUMENTS\endcsname{\reviewed{HLV}}
\expandafter\def\csname GW250211_043543_OBSERVINGINSTRUMENTS\endcsname{\reviewed{HLV}}
\expandafter\def\csname GW250213_151127_OBSERVINGINSTRUMENTS\endcsname{\reviewed{HLV}}
\expandafter\def\csname GW250226_224838_OBSERVINGINSTRUMENTS\endcsname{\reviewed{HL}}
\expandafter\def\csname GW250227_001245_OBSERVINGINSTRUMENTS\endcsname{\reviewed{HLV}}
\expandafter\def\csname GW250228_013839_OBSERVINGINSTRUMENTS\endcsname{\reviewed{HLV}}
\expandafter\def\csname GW250304_014131_OBSERVINGINSTRUMENTS\endcsname{\reviewed{HLV}}
\expandafter\def\csname GW250304_062245_OBSERVINGINSTRUMENTS\endcsname{\reviewed{HLV}}
\expandafter\def\csname GW250313_022623_OBSERVINGINSTRUMENTS\endcsname{\reviewed{HLV}}
\expandafter\def\csname GW250315_015805_OBSERVINGINSTRUMENTS\endcsname{\reviewed{HLV}}
\expandafter\def\csname GW250319_062536_OBSERVINGINSTRUMENTS\endcsname{\reviewed{HLV}}
\expandafter\def\csname GW250319_125814_OBSERVINGINSTRUMENTS\endcsname{\reviewed{HLV}}
\expandafter\def\csname GW250321_024326_OBSERVINGINSTRUMENTS\endcsname{\reviewed{HLV}}
\expandafter\def\csname GW250326_015406_OBSERVINGINSTRUMENTS\endcsname{\reviewed{HLV}}
\expandafter\def\csname GW250327_015331_OBSERVINGINSTRUMENTS\endcsname{\reviewed{HLV}}
\expandafter\def\csname GW250328_054027_OBSERVINGINSTRUMENTS\endcsname{\reviewed{HLV}}
\expandafter\def\csname GW250331_013448_OBSERVINGINSTRUMENTS\endcsname{\reviewed{HLV}}
\expandafter\def\csname GW250619_203353_OBSERVINGINSTRUMENTS\endcsname{\reviewed{LV}}
\expandafter\def\csname GW250628_182319_OBSERVINGINSTRUMENTS\endcsname{\reviewed{HLV}}
\expandafter\def\csname GW250629_055036_OBSERVINGINSTRUMENTS\endcsname{\reviewed{HLV}}
\expandafter\def\csname GW250629_121304_OBSERVINGINSTRUMENTS\endcsname{\reviewed{HL}}
\expandafter\def\csname GW250701_203440_OBSERVINGINSTRUMENTS\endcsname{\reviewed{L}}
\expandafter\def\csname GW250701_231746_OBSERVINGINSTRUMENTS\endcsname{\reviewed{L}}
\expandafter\def\csname GW250702_133200_OBSERVINGINSTRUMENTS\endcsname{\reviewed{HL}}
\expandafter\def\csname GW250704_043048_OBSERVINGINSTRUMENTS\endcsname{\reviewed{HLV}}
\expandafter\def\csname GW250704_132820_OBSERVINGINSTRUMENTS\endcsname{\reviewed{HLV}}
\expandafter\def\csname GW250705_162956_OBSERVINGINSTRUMENTS\endcsname{\reviewed{HLV}}
\expandafter\def\csname GW250711_032725_OBSERVINGINSTRUMENTS\endcsname{\reviewed{HLV}}
\expandafter\def\csname GW250711_064646_OBSERVINGINSTRUMENTS\endcsname{\reviewed{HL}}
\expandafter\def\csname GW250712_142532_OBSERVINGINSTRUMENTS\endcsname{\reviewed{HLV}}
\expandafter\def\csname GW250717_090104_OBSERVINGINSTRUMENTS\endcsname{\reviewed{HL}}
\expandafter\def\csname GW250725_040944_OBSERVINGINSTRUMENTS\endcsname{\reviewed{HLV}}
\expandafter\def\csname GW250725_042050_OBSERVINGINSTRUMENTS\endcsname{\reviewed{HLV}}
\expandafter\def\csname GW250726_082815_OBSERVINGINSTRUMENTS\endcsname{\reviewed{HLV}}
\expandafter\def\csname GW250727_180329_OBSERVINGINSTRUMENTS\endcsname{\reviewed{HLV}}
\expandafter\def\csname GW250727_200148_OBSERVINGINSTRUMENTS\endcsname{\reviewed{HLV}}
\expandafter\def\csname GW250727_220426_OBSERVINGINSTRUMENTS\endcsname{\reviewed{HLV}}
\expandafter\def\csname GW250802_202512_OBSERVINGINSTRUMENTS\endcsname{\reviewed{HL}}
\expandafter\def\csname GW250802_223937_OBSERVINGINSTRUMENTS\endcsname{\reviewed{HLV}}
\expandafter\def\csname GW250804_005531_OBSERVINGINSTRUMENTS\endcsname{\reviewed{HLV}}
\expandafter\def\csname GW250805_134908_OBSERVINGINSTRUMENTS\endcsname{\reviewed{HLV}}
\expandafter\def\csname GW250806_074831_OBSERVINGINSTRUMENTS\endcsname{\reviewed{HV}}
\expandafter\def\csname GW250810_024336_OBSERVINGINSTRUMENTS\endcsname{\reviewed{HLV}}
\expandafter\def\csname GW250810_091103_OBSERVINGINSTRUMENTS\endcsname{\reviewed{HLV}}
\expandafter\def\csname GW250810_142357_OBSERVINGINSTRUMENTS\endcsname{\reviewed{HV}}
\expandafter\def\csname GW250813_021200_OBSERVINGINSTRUMENTS\endcsname{\reviewed{HLV}}
\expandafter\def\csname GW250815_155141_OBSERVINGINSTRUMENTS\endcsname{\reviewed{HLV}}
\expandafter\def\csname GW250816_090243_OBSERVINGINSTRUMENTS\endcsname{\reviewed{LV}}
\expandafter\def\csname GW250818_020858_OBSERVINGINSTRUMENTS\endcsname{\reviewed{HLV}}
\expandafter\def\csname GW250827_012757_OBSERVINGINSTRUMENTS\endcsname{\reviewed{HLV}}
\expandafter\def\csname GW250827_224940_OBSERVINGINSTRUMENTS\endcsname{\reviewed{HLV}}
\expandafter\def\csname GW250830_032709_OBSERVINGINSTRUMENTS\endcsname{\reviewed{HL}}
\expandafter\def\csname GW250830_102418_OBSERVINGINSTRUMENTS\endcsname{\reviewed{HLV}}
\expandafter\def\csname GW250901_185941_OBSERVINGINSTRUMENTS\endcsname{\reviewed{HLV}}
\expandafter\def\csname GW250903_191818_OBSERVINGINSTRUMENTS\endcsname{\reviewed{HLV}}
\expandafter\def\csname GW250904_033307_OBSERVINGINSTRUMENTS\endcsname{\reviewed{HLV}}
\expandafter\def\csname GW250904_102208_OBSERVINGINSTRUMENTS\endcsname{\reviewed{HLV}}
\expandafter\def\csname GW250904_134952_OBSERVINGINSTRUMENTS\endcsname{\reviewed{HL}}
\expandafter\def\csname GW250906_122359_OBSERVINGINSTRUMENTS\endcsname{\reviewed{HLV}}
\expandafter\def\csname GW250908_143428_OBSERVINGINSTRUMENTS\endcsname{\reviewed{HV}}
\expandafter\def\csname GW250911_074639_OBSERVINGINSTRUMENTS\endcsname{\reviewed{HL}}
\expandafter\def\csname GW250912_064008_OBSERVINGINSTRUMENTS\endcsname{\reviewed{LV}}
\expandafter\def\csname GW250912_200417_OBSERVINGINSTRUMENTS\endcsname{\reviewed{LV}}
\expandafter\def\csname GW250917_132154_OBSERVINGINSTRUMENTS\endcsname{\reviewed{HV}}
\expandafter\def\csname GW250926_021111_OBSERVINGINSTRUMENTS\endcsname{\reviewed{HLV}}
\expandafter\def\csname GW250927_152448_OBSERVINGINSTRUMENTS\endcsname{\reviewed{HLV}}
\expandafter\def\csname GW250927_173041_OBSERVINGINSTRUMENTS\endcsname{\reviewed{HLV}}
\expandafter\def\csname GW250929_002732_OBSERVINGINSTRUMENTS\endcsname{\reviewed{HLV}}
\expandafter\def\csname GW250929_024108_OBSERVINGINSTRUMENTS\endcsname{\reviewed{HL}}
\expandafter\def\csname GW251006_233717_OBSERVINGINSTRUMENTS\endcsname{\reviewed{HLV}}
\expandafter\def\csname GW251007_073016_OBSERVINGINSTRUMENTS\endcsname{\reviewed{HL}}
\expandafter\def\csname GW251013_024414_OBSERVINGINSTRUMENTS\endcsname{\reviewed{HLV}}
\expandafter\def\csname GW251014_113323_OBSERVINGINSTRUMENTS\endcsname{\reviewed{HL}}
\expandafter\def\csname GW251016_125505_OBSERVINGINSTRUMENTS\endcsname{\reviewed{HL}}
\expandafter\def\csname GW251018_152547_OBSERVINGINSTRUMENTS\endcsname{\reviewed{HLV}}
\expandafter\def\csname GW251021_032215_OBSERVINGINSTRUMENTS\endcsname{\reviewed{HL}}
\expandafter\def\csname GW251026_211605_OBSERVINGINSTRUMENTS\endcsname{\reviewed{HL}}
\expandafter\def\csname GW251031_185915_OBSERVINGINSTRUMENTS\endcsname{\reviewed{HLV}}
\expandafter\def\csname GW251103_220526_OBSERVINGINSTRUMENTS\endcsname{\reviewed{HLV}}
\expandafter\def\csname GW251105_125919_OBSERVINGINSTRUMENTS\endcsname{\reviewed{HLV}}
\expandafter\def\csname GW251108_103243_OBSERVINGINSTRUMENTS\endcsname{\reviewed{HLV}}
\expandafter\def\csname GW251108_173726_OBSERVINGINSTRUMENTS\endcsname{\reviewed{HLV}}
\expandafter\def\csname GW251108_191328_OBSERVINGINSTRUMENTS\endcsname{\reviewed{HLV}}
\expandafter\def\csname GW251110_054357_OBSERVINGINSTRUMENTS\endcsname{\reviewed{HLV}}
\expandafter\def\csname GW251116_232221_OBSERVINGINSTRUMENTS\endcsname{\reviewed{HL}}
\expandafter\def\csname GW251117_213833_OBSERVINGINSTRUMENTS\endcsname{\reviewed{HL}}
\newcommand{\OBSERVINGINSTRUMENTS}[1]{\csname #1_OBSERVINGINSTRUMENTS\endcsname}

\DeclareRobustCommand{\NUMSINGLESNOTVETOED}{\reviewed{2}}

\DeclareRobustCommand{\NUMDOUBLESNOTVETOED}{\reviewed{19}}

\DeclareRobustCommand{\NUMTRIPLESNOTVETOED}{\reviewed{46}}

\DeclareRobustCommand{\NEWEVENTS}{\reviewed{4}}

\expandafter\def\csname GW250210_123213_NEWEVENTLIST\endcsname{\reviewed{GW250210_123213}}
\expandafter\def\csname GW250213_151127_NEWEVENTLIST\endcsname{\reviewed{GW250213_151127}}
\expandafter\def\csname GW250810_091103_NEWEVENTLIST\endcsname{\reviewed{GW250810_091103}}
\expandafter\def\csname GW250816_090243_NEWEVENTLIST\endcsname{\reviewed{GW250816_090243}}

\DeclareRobustCommand{\RETRACTIONS}{\reviewed{9}}

\DeclareRobustCommand{\NUMPUBLICRECOVERED}{\reviewed{62}}

\DeclareRobustCommand{\NUMPUBLICNOTRECOVERED}{\reviewed{6}}

\DeclareRobustCommand{\NUMPUBLICEVENTS}{\reviewed{1897}}

\expandafter\def\csname S250206dm_MISSEDPUBLICEVENTFAR\endcsname{\reviewed{\ensuremath{0.040}}}
\expandafter\def\csname S250223dk_MISSEDPUBLICEVENTFAR\endcsname{\reviewed{\ensuremath{460}}}
\expandafter\def\csname S250802dn_MISSEDPUBLICEVENTFAR\endcsname{\reviewed{\ensuremath{1.7}}}
\expandafter\def\csname S250814bg_MISSEDPUBLICEVENTFAR\endcsname{\reviewed{\ensuremath{3.8 \times 10^{3}}}}
\expandafter\def\csname S250818k_MISSEDPUBLICEVENTFAR\endcsname{\reviewed{\ensuremath{2.1}}}
\expandafter\def\csname S251112cm_MISSEDPUBLICEVENTFAR\endcsname{\reviewed{\ensuremath{0.16}}}

\expandafter\def\csname GW250129_035022_EVENTNAMEBOLD\endcsname{\reviewed{}}
\expandafter\def\csname GW250129_170803_EVENTNAMEBOLD\endcsname{\reviewed{}}
\expandafter\def\csname GW250131_031041_EVENTNAMEBOLD\endcsname{\reviewed{}}
\expandafter\def\csname GW250202_184902_EVENTNAMEBOLD\endcsname{\reviewed{}}
\expandafter\def\csname GW250204_052240_EVENTNAMEBOLD\endcsname{\reviewed{}}
\expandafter\def\csname GW250204_055259_EVENTNAMEBOLD\endcsname{\reviewed{}}
\expandafter\def\csname GW250205_103541_EVENTNAMEBOLD\endcsname{\reviewed{}}
\expandafter\def\csname GW250205_215215_EVENTNAMEBOLD\endcsname{\reviewed{}}
\expandafter\def\csname GW250206_212530_EVENTNAMEBOLD\endcsname{\reviewed{}}
\expandafter\def\csname GW250207_115645_EVENTNAMEBOLD\endcsname{\reviewed{}}
\expandafter\def\csname GW250207_160944_EVENTNAMEBOLD\endcsname{\reviewed{}}
\expandafter\def\csname GW250208_035106_EVENTNAMEBOLD\endcsname{\reviewed{}}
\expandafter\def\csname GW250208_112702_EVENTNAMEBOLD\endcsname{\reviewed{}}
\expandafter\def\csname GW250209_211438_EVENTNAMEBOLD\endcsname{\reviewed{}}
\expandafter\def\csname GW250210_123213_EVENTNAMEBOLD\endcsname{\reviewed{\bfseries}}
\expandafter\def\csname GW250211_022546_EVENTNAMEBOLD\endcsname{\reviewed{}}
\expandafter\def\csname GW250211_043543_EVENTNAMEBOLD\endcsname{\reviewed{}}
\expandafter\def\csname GW250213_151127_EVENTNAMEBOLD\endcsname{\reviewed{\bfseries}}
\expandafter\def\csname GW250226_224838_EVENTNAMEBOLD\endcsname{\reviewed{}}
\expandafter\def\csname GW250227_001245_EVENTNAMEBOLD\endcsname{\reviewed{}}
\expandafter\def\csname GW250228_013839_EVENTNAMEBOLD\endcsname{\reviewed{}}
\expandafter\def\csname GW250304_014131_EVENTNAMEBOLD\endcsname{\reviewed{}}
\expandafter\def\csname GW250304_062245_EVENTNAMEBOLD\endcsname{\reviewed{}}
\expandafter\def\csname GW250313_022623_EVENTNAMEBOLD\endcsname{\reviewed{}}
\expandafter\def\csname GW250315_015805_EVENTNAMEBOLD\endcsname{\reviewed{}}
\expandafter\def\csname GW250319_062536_EVENTNAMEBOLD\endcsname{\reviewed{}}
\expandafter\def\csname GW250319_125814_EVENTNAMEBOLD\endcsname{\reviewed{}}
\expandafter\def\csname GW250321_024326_EVENTNAMEBOLD\endcsname{\reviewed{}}
\expandafter\def\csname GW250326_015406_EVENTNAMEBOLD\endcsname{\reviewed{}}
\expandafter\def\csname GW250327_015331_EVENTNAMEBOLD\endcsname{\reviewed{}}
\expandafter\def\csname GW250328_054027_EVENTNAMEBOLD\endcsname{\reviewed{}}
\expandafter\def\csname GW250331_013448_EVENTNAMEBOLD\endcsname{\reviewed{}}
\expandafter\def\csname GW250619_203353_EVENTNAMEBOLD\endcsname{\reviewed{}}
\expandafter\def\csname GW250628_182319_EVENTNAMEBOLD\endcsname{\reviewed{}}
\expandafter\def\csname GW250629_055036_EVENTNAMEBOLD\endcsname{\reviewed{}}
\expandafter\def\csname GW250629_121304_EVENTNAMEBOLD\endcsname{\reviewed{}}
\expandafter\def\csname GW250701_203440_EVENTNAMEBOLD\endcsname{\reviewed{}}
\expandafter\def\csname GW250701_231746_EVENTNAMEBOLD\endcsname{\reviewed{}}
\expandafter\def\csname GW250702_133200_EVENTNAMEBOLD\endcsname{\reviewed{}}
\expandafter\def\csname GW250704_043048_EVENTNAMEBOLD\endcsname{\reviewed{}}
\expandafter\def\csname GW250704_132820_EVENTNAMEBOLD\endcsname{\reviewed{}}
\expandafter\def\csname GW250705_162956_EVENTNAMEBOLD\endcsname{\reviewed{}}
\expandafter\def\csname GW250711_032725_EVENTNAMEBOLD\endcsname{\reviewed{}}
\expandafter\def\csname GW250711_064646_EVENTNAMEBOLD\endcsname{\reviewed{}}
\expandafter\def\csname GW250712_142532_EVENTNAMEBOLD\endcsname{\reviewed{}}
\expandafter\def\csname GW250717_090104_EVENTNAMEBOLD\endcsname{\reviewed{}}
\expandafter\def\csname GW250725_040944_EVENTNAMEBOLD\endcsname{\reviewed{}}
\expandafter\def\csname GW250725_042050_EVENTNAMEBOLD\endcsname{\reviewed{}}
\expandafter\def\csname GW250726_082815_EVENTNAMEBOLD\endcsname{\reviewed{}}
\expandafter\def\csname GW250727_180329_EVENTNAMEBOLD\endcsname{\reviewed{}}
\expandafter\def\csname GW250727_200148_EVENTNAMEBOLD\endcsname{\reviewed{}}
\expandafter\def\csname GW250727_220426_EVENTNAMEBOLD\endcsname{\reviewed{}}
\expandafter\def\csname GW250802_202512_EVENTNAMEBOLD\endcsname{\reviewed{}}
\expandafter\def\csname GW250802_223937_EVENTNAMEBOLD\endcsname{\reviewed{}}
\expandafter\def\csname GW250804_005531_EVENTNAMEBOLD\endcsname{\reviewed{}}
\expandafter\def\csname GW250805_134908_EVENTNAMEBOLD\endcsname{\reviewed{}}
\expandafter\def\csname GW250806_074831_EVENTNAMEBOLD\endcsname{\reviewed{}}
\expandafter\def\csname GW250810_024336_EVENTNAMEBOLD\endcsname{\reviewed{}}
\expandafter\def\csname GW250810_091103_EVENTNAMEBOLD\endcsname{\reviewed{\bfseries}}
\expandafter\def\csname GW250810_142357_EVENTNAMEBOLD\endcsname{\reviewed{}}
\expandafter\def\csname GW250813_021200_EVENTNAMEBOLD\endcsname{\reviewed{}}
\expandafter\def\csname GW250815_155141_EVENTNAMEBOLD\endcsname{\reviewed{}}
\expandafter\def\csname GW250816_090243_EVENTNAMEBOLD\endcsname{\reviewed{\bfseries}}
\expandafter\def\csname GW250818_020858_EVENTNAMEBOLD\endcsname{\reviewed{}}
\expandafter\def\csname GW250827_012757_EVENTNAMEBOLD\endcsname{\reviewed{}}
\expandafter\def\csname GW250827_224940_EVENTNAMEBOLD\endcsname{\reviewed{}}
\expandafter\def\csname GW250830_032709_EVENTNAMEBOLD\endcsname{\reviewed{}}
\expandafter\def\csname GW250830_102418_EVENTNAMEBOLD\endcsname{\reviewed{}}
\expandafter\def\csname GW250901_185941_EVENTNAMEBOLD\endcsname{\reviewed{}}
\expandafter\def\csname GW250903_191818_EVENTNAMEBOLD\endcsname{\reviewed{}}
\expandafter\def\csname GW250904_033307_EVENTNAMEBOLD\endcsname{\reviewed{}}
\expandafter\def\csname GW250904_102208_EVENTNAMEBOLD\endcsname{\reviewed{}}
\expandafter\def\csname GW250904_134952_EVENTNAMEBOLD\endcsname{\reviewed{}}
\expandafter\def\csname GW250906_122359_EVENTNAMEBOLD\endcsname{\reviewed{}}
\expandafter\def\csname GW250908_143428_EVENTNAMEBOLD\endcsname{\reviewed{}}
\expandafter\def\csname GW250911_074639_EVENTNAMEBOLD\endcsname{\reviewed{}}
\expandafter\def\csname GW250912_064008_EVENTNAMEBOLD\endcsname{\reviewed{}}
\expandafter\def\csname GW250912_200417_EVENTNAMEBOLD\endcsname{\reviewed{}}
\expandafter\def\csname GW250917_132154_EVENTNAMEBOLD\endcsname{\reviewed{}}
\expandafter\def\csname GW250926_021111_EVENTNAMEBOLD\endcsname{\reviewed{}}
\expandafter\def\csname GW250927_152448_EVENTNAMEBOLD\endcsname{\reviewed{}}
\expandafter\def\csname GW250927_173041_EVENTNAMEBOLD\endcsname{\reviewed{}}
\expandafter\def\csname GW250929_002732_EVENTNAMEBOLD\endcsname{\reviewed{}}
\expandafter\def\csname GW250929_024108_EVENTNAMEBOLD\endcsname{\reviewed{}}
\expandafter\def\csname GW251006_233717_EVENTNAMEBOLD\endcsname{\reviewed{}}
\expandafter\def\csname GW251007_073016_EVENTNAMEBOLD\endcsname{\reviewed{}}
\expandafter\def\csname GW251013_024414_EVENTNAMEBOLD\endcsname{\reviewed{}}
\expandafter\def\csname GW251014_113323_EVENTNAMEBOLD\endcsname{\reviewed{}}
\expandafter\def\csname GW251016_125505_EVENTNAMEBOLD\endcsname{\reviewed{}}
\expandafter\def\csname GW251018_152547_EVENTNAMEBOLD\endcsname{\reviewed{}}
\expandafter\def\csname GW251021_032215_EVENTNAMEBOLD\endcsname{\reviewed{}}
\expandafter\def\csname GW251026_211605_EVENTNAMEBOLD\endcsname{\reviewed{}}
\expandafter\def\csname GW251031_185915_EVENTNAMEBOLD\endcsname{\reviewed{}}
\expandafter\def\csname GW251103_220526_EVENTNAMEBOLD\endcsname{\reviewed{}}
\expandafter\def\csname GW251105_125919_EVENTNAMEBOLD\endcsname{\reviewed{}}
\expandafter\def\csname GW251108_103243_EVENTNAMEBOLD\endcsname{\reviewed{}}
\expandafter\def\csname GW251108_173726_EVENTNAMEBOLD\endcsname{\reviewed{}}
\expandafter\def\csname GW251108_191328_EVENTNAMEBOLD\endcsname{\reviewed{}}
\expandafter\def\csname GW251110_054357_EVENTNAMEBOLD\endcsname{\reviewed{}}
\expandafter\def\csname GW251116_232221_EVENTNAMEBOLD\endcsname{\reviewed{}}
\expandafter\def\csname GW251117_213833_EVENTNAMEBOLD\endcsname{\reviewed{}}
\newcommand{\EVENTNAMEBOLD}[1]{\csname #1_EVENTNAMEBOLD\endcsname}

\DeclareRobustCommand{\NUMSIGOFFLINELOWSIGONLINE}{\reviewed{4}}

\expandafter\def\csname GW250129_035022_MAXPASTRO\endcsname{\reviewed{0.53}}
\expandafter\def\csname GW250129_170803_MAXPASTRO\endcsname{\reviewed{0.52}}
\expandafter\def\csname GW250131_031041_MAXPASTRO\endcsname{\reviewed{0.56}}
\expandafter\def\csname GW250202_184902_MAXPASTRO\endcsname{\reviewed{0.96}}
\expandafter\def\csname GW250204_052240_MAXPASTRO\endcsname{\reviewed{0.86}}
\expandafter\def\csname GW250204_055259_MAXPASTRO\endcsname{\reviewed{\ensuremath{>0.99}}}
\expandafter\def\csname GW250205_103541_MAXPASTRO\endcsname{\reviewed{\ensuremath{>0.99}}}
\expandafter\def\csname GW250205_215215_MAXPASTRO\endcsname{\reviewed{\ensuremath{>0.99}}}
\expandafter\def\csname GW250206_212530_MAXPASTRO\endcsname{\reviewed{0.75}}
\expandafter\def\csname GW250207_115645_MAXPASTRO\endcsname{\reviewed{\ensuremath{>0.99}}}
\expandafter\def\csname GW250207_160944_MAXPASTRO\endcsname{\reviewed{0.62}}
\expandafter\def\csname GW250208_035106_MAXPASTRO\endcsname{\reviewed{\ensuremath{>0.99}}}
\expandafter\def\csname GW250208_112702_MAXPASTRO\endcsname{\reviewed{0.92}}
\expandafter\def\csname GW250209_211438_MAXPASTRO\endcsname{\reviewed{0.56}}
\expandafter\def\csname GW250210_123213_MAXPASTRO\endcsname{\reviewed{0.91}}
\expandafter\def\csname GW250211_022546_MAXPASTRO\endcsname{\reviewed{\ensuremath{>0.99}}}
\expandafter\def\csname GW250211_043543_MAXPASTRO\endcsname{\reviewed{\ensuremath{>0.99}}}
\expandafter\def\csname GW250213_151127_MAXPASTRO\endcsname{\reviewed{\ensuremath{>0.99}}}
\expandafter\def\csname GW250226_224838_MAXPASTRO\endcsname{\reviewed{\ensuremath{>0.99}}}
\expandafter\def\csname GW250227_001245_MAXPASTRO\endcsname{\reviewed{\ensuremath{>0.99}}}
\expandafter\def\csname GW250228_013839_MAXPASTRO\endcsname{\reviewed{0.52}}
\expandafter\def\csname GW250304_014131_MAXPASTRO\endcsname{\reviewed{0.98}}
\expandafter\def\csname GW250304_062245_MAXPASTRO\endcsname{\reviewed{0.98}}
\expandafter\def\csname GW250313_022623_MAXPASTRO\endcsname{\reviewed{0.63}}
\expandafter\def\csname GW250315_015805_MAXPASTRO\endcsname{\reviewed{0.53}}
\expandafter\def\csname GW250319_062536_MAXPASTRO\endcsname{\reviewed{\ensuremath{>0.99}}}
\expandafter\def\csname GW250319_125814_MAXPASTRO\endcsname{\reviewed{0.55}}
\expandafter\def\csname GW250321_024326_MAXPASTRO\endcsname{\reviewed{0.69}}
\expandafter\def\csname GW250326_015406_MAXPASTRO\endcsname{\reviewed{\ensuremath{>0.99}}}
\expandafter\def\csname GW250327_015331_MAXPASTRO\endcsname{\reviewed{0.95}}
\expandafter\def\csname GW250328_054027_MAXPASTRO\endcsname{\reviewed{\ensuremath{>0.99}}}
\expandafter\def\csname GW250331_013448_MAXPASTRO\endcsname{\reviewed{\ensuremath{>0.99}}}
\expandafter\def\csname GW250619_203353_MAXPASTRO\endcsname{\reviewed{0.61}}
\expandafter\def\csname GW250628_182319_MAXPASTRO\endcsname{\reviewed{\ensuremath{>0.99}}}
\expandafter\def\csname GW250629_055036_MAXPASTRO\endcsname{\reviewed{\ensuremath{>0.99}}}
\expandafter\def\csname GW250629_121304_MAXPASTRO\endcsname{\reviewed{\ensuremath{>0.99}}}
\expandafter\def\csname GW250701_203440_MAXPASTRO\endcsname{\reviewed{\ensuremath{>0.99}}}
\expandafter\def\csname GW250701_231746_MAXPASTRO\endcsname{\reviewed{\ensuremath{>0.99}}}
\expandafter\def\csname GW250702_133200_MAXPASTRO\endcsname{\reviewed{0.98}}
\expandafter\def\csname GW250704_043048_MAXPASTRO\endcsname{\reviewed{\ensuremath{>0.99}}}
\expandafter\def\csname GW250704_132820_MAXPASTRO\endcsname{\reviewed{0.72}}
\expandafter\def\csname GW250705_162956_MAXPASTRO\endcsname{\reviewed{\ensuremath{>0.99}}}
\expandafter\def\csname GW250711_032725_MAXPASTRO\endcsname{\reviewed{\ensuremath{>0.99}}}
\expandafter\def\csname GW250711_064646_MAXPASTRO\endcsname{\reviewed{0.55}}
\expandafter\def\csname GW250712_142532_MAXPASTRO\endcsname{\reviewed{\ensuremath{>0.99}}}
\expandafter\def\csname GW250717_090104_MAXPASTRO\endcsname{\reviewed{0.96}}
\expandafter\def\csname GW250725_040944_MAXPASTRO\endcsname{\reviewed{\ensuremath{>0.99}}}
\expandafter\def\csname GW250725_042050_MAXPASTRO\endcsname{\reviewed{\ensuremath{>0.99}}}
\expandafter\def\csname GW250726_082815_MAXPASTRO\endcsname{\reviewed{\ensuremath{>0.99}}}
\expandafter\def\csname GW250727_180329_MAXPASTRO\endcsname{\reviewed{\ensuremath{>0.99}}}
\expandafter\def\csname GW250727_200148_MAXPASTRO\endcsname{\reviewed{\ensuremath{>0.99}}}
\expandafter\def\csname GW250727_220426_MAXPASTRO\endcsname{\reviewed{0.66}}
\expandafter\def\csname GW250802_202512_MAXPASTRO\endcsname{\reviewed{0.77}}
\expandafter\def\csname GW250802_223937_MAXPASTRO\endcsname{\reviewed{0.64}}
\expandafter\def\csname GW250804_005531_MAXPASTRO\endcsname{\reviewed{0.55}}
\expandafter\def\csname GW250805_134908_MAXPASTRO\endcsname{\reviewed{0.83}}
\expandafter\def\csname GW250806_074831_MAXPASTRO\endcsname{\reviewed{0.58}}
\expandafter\def\csname GW250810_024336_MAXPASTRO\endcsname{\reviewed{0.57}}
\expandafter\def\csname GW250810_091103_MAXPASTRO\endcsname{\reviewed{0.85}}
\expandafter\def\csname GW250810_142357_MAXPASTRO\endcsname{\reviewed{\ensuremath{>0.99}}}
\expandafter\def\csname GW250813_021200_MAXPASTRO\endcsname{\reviewed{\ensuremath{>0.99}}}
\expandafter\def\csname GW250815_155141_MAXPASTRO\endcsname{\reviewed{0.60}}
\expandafter\def\csname GW250816_090243_MAXPASTRO\endcsname{\reviewed{0.67}}
\expandafter\def\csname GW250818_020858_MAXPASTRO\endcsname{\reviewed{\ensuremath{>0.99}}}
\expandafter\def\csname GW250827_012757_MAXPASTRO\endcsname{\reviewed{\ensuremath{>0.99}}}
\expandafter\def\csname GW250827_224940_MAXPASTRO\endcsname{\reviewed{\ensuremath{>0.99}}}
\expandafter\def\csname GW250830_032709_MAXPASTRO\endcsname{\reviewed{\ensuremath{>0.99}}}
\expandafter\def\csname GW250830_102418_MAXPASTRO\endcsname{\reviewed{\ensuremath{>0.99}}}
\expandafter\def\csname GW250901_185941_MAXPASTRO\endcsname{\reviewed{\ensuremath{>0.99}}}
\expandafter\def\csname GW250903_191818_MAXPASTRO\endcsname{\reviewed{0.84}}
\expandafter\def\csname GW250904_033307_MAXPASTRO\endcsname{\reviewed{\ensuremath{>0.99}}}
\expandafter\def\csname GW250904_102208_MAXPASTRO\endcsname{\reviewed{\ensuremath{>0.99}}}
\expandafter\def\csname GW250904_134952_MAXPASTRO\endcsname{\reviewed{\ensuremath{>0.99}}}
\expandafter\def\csname GW250906_122359_MAXPASTRO\endcsname{\reviewed{\ensuremath{>0.99}}}
\expandafter\def\csname GW250908_143428_MAXPASTRO\endcsname{\reviewed{\ensuremath{>0.99}}}
\expandafter\def\csname GW250911_074639_MAXPASTRO\endcsname{\reviewed{\ensuremath{>0.99}}}
\expandafter\def\csname GW250912_064008_MAXPASTRO\endcsname{\reviewed{\ensuremath{>0.99}}}
\expandafter\def\csname GW250912_200417_MAXPASTRO\endcsname{\reviewed{0.70}}
\expandafter\def\csname GW250917_132154_MAXPASTRO\endcsname{\reviewed{\ensuremath{>0.99}}}
\expandafter\def\csname GW250926_021111_MAXPASTRO\endcsname{\reviewed{0.78}}
\expandafter\def\csname GW250927_152448_MAXPASTRO\endcsname{\reviewed{\ensuremath{>0.99}}}
\expandafter\def\csname GW250927_173041_MAXPASTRO\endcsname{\reviewed{0.99}}
\expandafter\def\csname GW250929_002732_MAXPASTRO\endcsname{\reviewed{\ensuremath{>0.99}}}
\expandafter\def\csname GW250929_024108_MAXPASTRO\endcsname{\reviewed{0.62}}
\expandafter\def\csname GW251006_233717_MAXPASTRO\endcsname{\reviewed{\ensuremath{>0.99}}}
\expandafter\def\csname GW251007_073016_MAXPASTRO\endcsname{\reviewed{0.79}}
\expandafter\def\csname GW251013_024414_MAXPASTRO\endcsname{\reviewed{\ensuremath{>0.99}}}
\expandafter\def\csname GW251014_113323_MAXPASTRO\endcsname{\reviewed{\ensuremath{>0.99}}}
\expandafter\def\csname GW251016_125505_MAXPASTRO\endcsname{\reviewed{0.71}}
\expandafter\def\csname GW251018_152547_MAXPASTRO\endcsname{\reviewed{\ensuremath{>0.99}}}
\expandafter\def\csname GW251021_032215_MAXPASTRO\endcsname{\reviewed{\ensuremath{>0.99}}}
\expandafter\def\csname GW251026_211605_MAXPASTRO\endcsname{\reviewed{\ensuremath{>0.99}}}
\expandafter\def\csname GW251031_185915_MAXPASTRO\endcsname{\reviewed{\ensuremath{>0.99}}}
\expandafter\def\csname GW251103_220526_MAXPASTRO\endcsname{\reviewed{\ensuremath{>0.99}}}
\expandafter\def\csname GW251105_125919_MAXPASTRO\endcsname{\reviewed{\ensuremath{>0.99}}}
\expandafter\def\csname GW251108_103243_MAXPASTRO\endcsname{\reviewed{\ensuremath{>0.99}}}
\expandafter\def\csname GW251108_173726_MAXPASTRO\endcsname{\reviewed{0.60}}
\expandafter\def\csname GW251108_191328_MAXPASTRO\endcsname{\reviewed{\ensuremath{>0.99}}}
\expandafter\def\csname GW251110_054357_MAXPASTRO\endcsname{\reviewed{0.83}}
\expandafter\def\csname GW251116_232221_MAXPASTRO\endcsname{\reviewed{\ensuremath{>0.99}}}
\expandafter\def\csname GW251117_213833_MAXPASTRO\endcsname{\reviewed{\ensuremath{>0.99}}}

\expandafter\def\csname GW250129_035022_CWBPTERRES\endcsname{\reviewed{0.4694}}
\expandafter\def\csname GW250129_170803_CWBPTERRES\endcsname{\reviewed{\text{--}}}
\expandafter\def\csname GW250131_031041_CWBPTERRES\endcsname{\reviewed{\text{--}}}
\expandafter\def\csname GW250202_184902_CWBPTERRES\endcsname{\reviewed{\text{--}}}
\expandafter\def\csname GW250204_052240_CWBPTERRES\endcsname{\reviewed{\text{--}}}
\expandafter\def\csname GW250204_055259_CWBPTERRES\endcsname{\reviewed{0.0007}}
\expandafter\def\csname GW250205_103541_CWBPTERRES\endcsname{\reviewed{0.972}}
\expandafter\def\csname GW250205_215215_CWBPTERRES\endcsname{\reviewed{0.6103}}
\expandafter\def\csname GW250206_212530_CWBPTERRES\endcsname{\reviewed{\text{--}}}
\expandafter\def\csname GW250207_115645_CWBPTERRES\endcsname{\reviewed{\text{--}}}
\expandafter\def\csname GW250207_160944_CWBPTERRES\endcsname{\reviewed{0.377}}
\expandafter\def\csname GW250208_035106_CWBPTERRES\endcsname{\reviewed{\text{--}}}
\expandafter\def\csname GW250208_112702_CWBPTERRES\endcsname{\reviewed{0.0819}}
\expandafter\def\csname GW250209_211438_CWBPTERRES\endcsname{\reviewed{\text{--}}}
\expandafter\def\csname GW250210_123213_CWBPTERRES\endcsname{\reviewed{\text{--}}}
\expandafter\def\csname GW250211_022546_CWBPTERRES\endcsname{\reviewed{0.3844}}
\expandafter\def\csname GW250211_043543_CWBPTERRES\endcsname{\reviewed{0.1925}}
\expandafter\def\csname GW250213_151127_CWBPTERRES\endcsname{\reviewed{\text{--}}}
\expandafter\def\csname GW250226_224838_CWBPTERRES\endcsname{\reviewed{0.002}}
\expandafter\def\csname GW250227_001245_CWBPTERRES\endcsname{\reviewed{\text{--}}}
\expandafter\def\csname GW250228_013839_CWBPTERRES\endcsname{\reviewed{\text{--}}}
\expandafter\def\csname GW250304_014131_CWBPTERRES\endcsname{\reviewed{\text{--}}}
\expandafter\def\csname GW250304_062245_CWBPTERRES\endcsname{\reviewed{\text{--}}}
\expandafter\def\csname GW250313_022623_CWBPTERRES\endcsname{\reviewed{\text{--}}}
\expandafter\def\csname GW250315_015805_CWBPTERRES\endcsname{\reviewed{\text{--}}}
\expandafter\def\csname GW250319_062536_CWBPTERRES\endcsname{\reviewed{\text{--}}}
\expandafter\def\csname GW250319_125814_CWBPTERRES\endcsname{\reviewed{\text{--}}}
\expandafter\def\csname GW250321_024326_CWBPTERRES\endcsname{\reviewed{0.895}}
\expandafter\def\csname GW250326_015406_CWBPTERRES\endcsname{\reviewed{0.0006}}
\expandafter\def\csname GW250327_015331_CWBPTERRES\endcsname{\reviewed{\text{--}}}
\expandafter\def\csname GW250328_054027_CWBPTERRES\endcsname{\reviewed{0.0001}}
\expandafter\def\csname GW250331_013448_CWBPTERRES\endcsname{\reviewed{0.0}}
\expandafter\def\csname GW250619_203353_CWBPTERRES\endcsname{\reviewed{\text{--}}}
\expandafter\def\csname GW250628_182319_CWBPTERRES\endcsname{\reviewed{0.9287}}
\expandafter\def\csname GW250629_055036_CWBPTERRES\endcsname{\reviewed{0.0008}}
\expandafter\def\csname GW250629_121304_CWBPTERRES\endcsname{\reviewed{0.0021}}
\expandafter\def\csname GW250701_203440_CWBPTERRES\endcsname{\reviewed{\text{--}}}
\expandafter\def\csname GW250701_231746_CWBPTERRES\endcsname{\reviewed{\text{--}}}
\expandafter\def\csname GW250702_133200_CWBPTERRES\endcsname{\reviewed{0.6894}}
\expandafter\def\csname GW250704_043048_CWBPTERRES\endcsname{\reviewed{0.1693}}
\expandafter\def\csname GW250704_132820_CWBPTERRES\endcsname{\reviewed{0.4769}}
\expandafter\def\csname GW250705_162956_CWBPTERRES\endcsname{\reviewed{\text{--}}}
\expandafter\def\csname GW250711_032725_CWBPTERRES\endcsname{\reviewed{0.4405}}
\expandafter\def\csname GW250711_064646_CWBPTERRES\endcsname{\reviewed{0.4533}}
\expandafter\def\csname GW250712_142532_CWBPTERRES\endcsname{\reviewed{0.0016}}
\expandafter\def\csname GW250717_090104_CWBPTERRES\endcsname{\reviewed{0.5552}}
\expandafter\def\csname GW250725_040944_CWBPTERRES\endcsname{\reviewed{\text{--}}}
\expandafter\def\csname GW250725_042050_CWBPTERRES\endcsname{\reviewed{0.1279}}
\expandafter\def\csname GW250726_082815_CWBPTERRES\endcsname{\reviewed{0.0}}
\expandafter\def\csname GW250727_180329_CWBPTERRES\endcsname{\reviewed{0.0}}
\expandafter\def\csname GW250727_200148_CWBPTERRES\endcsname{\reviewed{0.0016}}
\expandafter\def\csname GW250727_220426_CWBPTERRES\endcsname{\reviewed{0.9937}}
\expandafter\def\csname GW250802_202512_CWBPTERRES\endcsname{\reviewed{0.9801}}
\expandafter\def\csname GW250802_223937_CWBPTERRES\endcsname{\reviewed{\text{--}}}
\expandafter\def\csname GW250804_005531_CWBPTERRES\endcsname{\reviewed{\text{--}}}
\expandafter\def\csname GW250805_134908_CWBPTERRES\endcsname{\reviewed{\text{--}}}
\expandafter\def\csname GW250806_074831_CWBPTERRES\endcsname{\reviewed{\text{--}}}
\expandafter\def\csname GW250810_024336_CWBPTERRES\endcsname{\reviewed{\text{--}}}
\expandafter\def\csname GW250810_091103_CWBPTERRES\endcsname{\reviewed{\text{--}}}
\expandafter\def\csname GW250810_142357_CWBPTERRES\endcsname{\reviewed{\text{--}}}
\expandafter\def\csname GW250813_021200_CWBPTERRES\endcsname{\reviewed{0.0}}
\expandafter\def\csname GW250815_155141_CWBPTERRES\endcsname{\reviewed{0.3985}}
\expandafter\def\csname GW250816_090243_CWBPTERRES\endcsname{\reviewed{\text{--}}}
\expandafter\def\csname GW250818_020858_CWBPTERRES\endcsname{\reviewed{\text{--}}}
\expandafter\def\csname GW250827_012757_CWBPTERRES\endcsname{\reviewed{0.0}}
\expandafter\def\csname GW250827_224940_CWBPTERRES\endcsname{\reviewed{\text{--}}}
\expandafter\def\csname GW250830_032709_CWBPTERRES\endcsname{\reviewed{0.0}}
\expandafter\def\csname GW250830_102418_CWBPTERRES\endcsname{\reviewed{0.0}}
\expandafter\def\csname GW250901_185941_CWBPTERRES\endcsname{\reviewed{0.7781}}
\expandafter\def\csname GW250903_191818_CWBPTERRES\endcsname{\reviewed{\text{--}}}
\expandafter\def\csname GW250904_033307_CWBPTERRES\endcsname{\reviewed{0.0}}
\expandafter\def\csname GW250904_102208_CWBPTERRES\endcsname{\reviewed{0.0}}
\expandafter\def\csname GW250904_134952_CWBPTERRES\endcsname{\reviewed{0.0}}
\expandafter\def\csname GW250906_122359_CWBPTERRES\endcsname{\reviewed{0.4976}}
\expandafter\def\csname GW250908_143428_CWBPTERRES\endcsname{\reviewed{\text{--}}}
\expandafter\def\csname GW250911_074639_CWBPTERRES\endcsname{\reviewed{\text{--}}}
\expandafter\def\csname GW250912_064008_CWBPTERRES\endcsname{\reviewed{\text{--}}}
\expandafter\def\csname GW250912_200417_CWBPTERRES\endcsname{\reviewed{\text{--}}}
\expandafter\def\csname GW250917_132154_CWBPTERRES\endcsname{\reviewed{\text{--}}}
\expandafter\def\csname GW250926_021111_CWBPTERRES\endcsname{\reviewed{\text{--}}}
\expandafter\def\csname GW250927_152448_CWBPTERRES\endcsname{\reviewed{0.9378}}
\expandafter\def\csname GW250927_173041_CWBPTERRES\endcsname{\reviewed{\text{--}}}
\expandafter\def\csname GW250929_002732_CWBPTERRES\endcsname{\reviewed{0.0017}}
\expandafter\def\csname GW250929_024108_CWBPTERRES\endcsname{\reviewed{0.3818}}
\expandafter\def\csname GW251006_233717_CWBPTERRES\endcsname{\reviewed{0.9548}}
\expandafter\def\csname GW251007_073016_CWBPTERRES\endcsname{\reviewed{\text{--}}}
\expandafter\def\csname GW251013_024414_CWBPTERRES\endcsname{\reviewed{0.0005}}
\expandafter\def\csname GW251014_113323_CWBPTERRES\endcsname{\reviewed{0.0001}}
\expandafter\def\csname GW251016_125505_CWBPTERRES\endcsname{\reviewed{\text{--}}}
\expandafter\def\csname GW251018_152547_CWBPTERRES\endcsname{\reviewed{0.0}}
\expandafter\def\csname GW251021_032215_CWBPTERRES\endcsname{\reviewed{0.0005}}
\expandafter\def\csname GW251026_211605_CWBPTERRES\endcsname{\reviewed{0.0006}}
\expandafter\def\csname GW251031_185915_CWBPTERRES\endcsname{\reviewed{0.0}}
\expandafter\def\csname GW251103_220526_CWBPTERRES\endcsname{\reviewed{0.0008}}
\expandafter\def\csname GW251105_125919_CWBPTERRES\endcsname{\reviewed{0.0}}
\expandafter\def\csname GW251108_103243_CWBPTERRES\endcsname{\reviewed{\text{--}}}
\expandafter\def\csname GW251108_173726_CWBPTERRES\endcsname{\reviewed{0.4011}}
\expandafter\def\csname GW251108_191328_CWBPTERRES\endcsname{\reviewed{0.0}}
\expandafter\def\csname GW251110_054357_CWBPTERRES\endcsname{\reviewed{0.3924}}
\expandafter\def\csname GW251116_232221_CWBPTERRES\endcsname{\reviewed{0.0001}}
\expandafter\def\csname GW251117_213833_CWBPTERRES\endcsname{\reviewed{0.0}}

\expandafter\def\csname GW250129_035022_CWBPASTRO\endcsname{\reviewed{0.53}}
\expandafter\def\csname GW250129_170803_CWBPASTRO\endcsname{\reviewed{\text{--}}}
\expandafter\def\csname GW250131_031041_CWBPASTRO\endcsname{\reviewed{\text{--}}}
\expandafter\def\csname GW250202_184902_CWBPASTRO\endcsname{\reviewed{\text{--}}}
\expandafter\def\csname GW250204_052240_CWBPASTRO\endcsname{\reviewed{\text{--}}}
\expandafter\def\csname GW250204_055259_CWBPASTRO\endcsname{\reviewed{\ensuremath{>0.99}}}
\expandafter\def\csname GW250205_103541_CWBPASTRO\endcsname{\reviewed{0.03}}
\expandafter\def\csname GW250205_215215_CWBPASTRO\endcsname{\reviewed{0.39}}
\expandafter\def\csname GW250206_212530_CWBPASTRO\endcsname{\reviewed{\text{--}}}
\expandafter\def\csname GW250207_115645_CWBPASTRO\endcsname{\reviewed{\text{--}}}
\expandafter\def\csname GW250207_160944_CWBPASTRO\endcsname{\reviewed{0.62}}
\expandafter\def\csname GW250208_035106_CWBPASTRO\endcsname{\reviewed{\text{--}}}
\expandafter\def\csname GW250208_112702_CWBPASTRO\endcsname{\reviewed{0.92}}
\expandafter\def\csname GW250209_211438_CWBPASTRO\endcsname{\reviewed{\text{--}}}
\expandafter\def\csname GW250210_123213_CWBPASTRO\endcsname{\reviewed{\text{--}}}
\expandafter\def\csname GW250211_022546_CWBPASTRO\endcsname{\reviewed{0.62}}
\expandafter\def\csname GW250211_043543_CWBPASTRO\endcsname{\reviewed{0.81}}
\expandafter\def\csname GW250213_151127_CWBPASTRO\endcsname{\reviewed{\text{--}}}
\expandafter\def\csname GW250226_224838_CWBPASTRO\endcsname{\reviewed{\ensuremath{>0.99}}}
\expandafter\def\csname GW250227_001245_CWBPASTRO\endcsname{\reviewed{\text{--}}}
\expandafter\def\csname GW250228_013839_CWBPASTRO\endcsname{\reviewed{\text{--}}}
\expandafter\def\csname GW250304_014131_CWBPASTRO\endcsname{\reviewed{\text{--}}}
\expandafter\def\csname GW250304_062245_CWBPASTRO\endcsname{\reviewed{\text{--}}}
\expandafter\def\csname GW250313_022623_CWBPASTRO\endcsname{\reviewed{\text{--}}}
\expandafter\def\csname GW250315_015805_CWBPASTRO\endcsname{\reviewed{\text{--}}}
\expandafter\def\csname GW250319_062536_CWBPASTRO\endcsname{\reviewed{\text{--}}}
\expandafter\def\csname GW250319_125814_CWBPASTRO\endcsname{\reviewed{\text{--}}}
\expandafter\def\csname GW250321_024326_CWBPASTRO\endcsname{\reviewed{0.10}}
\expandafter\def\csname GW250326_015406_CWBPASTRO\endcsname{\reviewed{\ensuremath{>0.99}}}
\expandafter\def\csname GW250327_015331_CWBPASTRO\endcsname{\reviewed{\text{--}}}
\expandafter\def\csname GW250328_054027_CWBPASTRO\endcsname{\reviewed{\ensuremath{>0.99}}}
\expandafter\def\csname GW250331_013448_CWBPASTRO\endcsname{\reviewed{\ensuremath{>0.99}}}
\expandafter\def\csname GW250619_203353_CWBPASTRO\endcsname{\reviewed{\text{--}}}
\expandafter\def\csname GW250628_182319_CWBPASTRO\endcsname{\reviewed{0.07}}
\expandafter\def\csname GW250629_055036_CWBPASTRO\endcsname{\reviewed{\ensuremath{>0.99}}}
\expandafter\def\csname GW250629_121304_CWBPASTRO\endcsname{\reviewed{\ensuremath{>0.99}}}
\expandafter\def\csname GW250701_203440_CWBPASTRO\endcsname{\reviewed{\text{--}}}
\expandafter\def\csname GW250701_231746_CWBPASTRO\endcsname{\reviewed{\text{--}}}
\expandafter\def\csname GW250702_133200_CWBPASTRO\endcsname{\reviewed{0.31}}
\expandafter\def\csname GW250704_043048_CWBPASTRO\endcsname{\reviewed{0.83}}
\expandafter\def\csname GW250704_132820_CWBPASTRO\endcsname{\reviewed{0.52}}
\expandafter\def\csname GW250705_162956_CWBPASTRO\endcsname{\reviewed{\text{--}}}
\expandafter\def\csname GW250711_032725_CWBPASTRO\endcsname{\reviewed{0.56}}
\expandafter\def\csname GW250711_064646_CWBPASTRO\endcsname{\reviewed{0.55}}
\expandafter\def\csname GW250712_142532_CWBPASTRO\endcsname{\reviewed{\ensuremath{>0.99}}}
\expandafter\def\csname GW250717_090104_CWBPASTRO\endcsname{\reviewed{0.44}}
\expandafter\def\csname GW250725_040944_CWBPASTRO\endcsname{\reviewed{\text{--}}}
\expandafter\def\csname GW250725_042050_CWBPASTRO\endcsname{\reviewed{0.87}}
\expandafter\def\csname GW250726_082815_CWBPASTRO\endcsname{\reviewed{\ensuremath{>0.99}}}
\expandafter\def\csname GW250727_180329_CWBPASTRO\endcsname{\reviewed{\ensuremath{>0.99}}}
\expandafter\def\csname GW250727_200148_CWBPASTRO\endcsname{\reviewed{\ensuremath{>0.99}}}
\expandafter\def\csname GW250727_220426_CWBPASTRO\endcsname{\reviewed{\ensuremath{<0.01}}}
\expandafter\def\csname GW250802_202512_CWBPASTRO\endcsname{\reviewed{0.02}}
\expandafter\def\csname GW250802_223937_CWBPASTRO\endcsname{\reviewed{\text{--}}}
\expandafter\def\csname GW250804_005531_CWBPASTRO\endcsname{\reviewed{\text{--}}}
\expandafter\def\csname GW250805_134908_CWBPASTRO\endcsname{\reviewed{\text{--}}}
\expandafter\def\csname GW250806_074831_CWBPASTRO\endcsname{\reviewed{\text{--}}}
\expandafter\def\csname GW250810_024336_CWBPASTRO\endcsname{\reviewed{\text{--}}}
\expandafter\def\csname GW250810_091103_CWBPASTRO\endcsname{\reviewed{\text{--}}}
\expandafter\def\csname GW250810_142357_CWBPASTRO\endcsname{\reviewed{\text{--}}}
\expandafter\def\csname GW250813_021200_CWBPASTRO\endcsname{\reviewed{\ensuremath{>0.99}}}
\expandafter\def\csname GW250815_155141_CWBPASTRO\endcsname{\reviewed{0.60}}
\expandafter\def\csname GW250816_090243_CWBPASTRO\endcsname{\reviewed{\text{--}}}
\expandafter\def\csname GW250818_020858_CWBPASTRO\endcsname{\reviewed{\text{--}}}
\expandafter\def\csname GW250827_012757_CWBPASTRO\endcsname{\reviewed{\ensuremath{>0.99}}}
\expandafter\def\csname GW250827_224940_CWBPASTRO\endcsname{\reviewed{\text{--}}}
\expandafter\def\csname GW250830_032709_CWBPASTRO\endcsname{\reviewed{\ensuremath{>0.99}}}
\expandafter\def\csname GW250830_102418_CWBPASTRO\endcsname{\reviewed{\ensuremath{>0.99}}}
\expandafter\def\csname GW250901_185941_CWBPASTRO\endcsname{\reviewed{0.22}}
\expandafter\def\csname GW250903_191818_CWBPASTRO\endcsname{\reviewed{\text{--}}}
\expandafter\def\csname GW250904_033307_CWBPASTRO\endcsname{\reviewed{\ensuremath{>0.99}}}
\expandafter\def\csname GW250904_102208_CWBPASTRO\endcsname{\reviewed{\ensuremath{>0.99}}}
\expandafter\def\csname GW250904_134952_CWBPASTRO\endcsname{\reviewed{\ensuremath{>0.99}}}
\expandafter\def\csname GW250906_122359_CWBPASTRO\endcsname{\reviewed{0.50}}
\expandafter\def\csname GW250908_143428_CWBPASTRO\endcsname{\reviewed{\text{--}}}
\expandafter\def\csname GW250911_074639_CWBPASTRO\endcsname{\reviewed{\text{--}}}
\expandafter\def\csname GW250912_064008_CWBPASTRO\endcsname{\reviewed{\text{--}}}
\expandafter\def\csname GW250912_200417_CWBPASTRO\endcsname{\reviewed{\text{--}}}
\expandafter\def\csname GW250917_132154_CWBPASTRO\endcsname{\reviewed{\text{--}}}
\expandafter\def\csname GW250926_021111_CWBPASTRO\endcsname{\reviewed{\text{--}}}
\expandafter\def\csname GW250927_152448_CWBPASTRO\endcsname{\reviewed{0.06}}
\expandafter\def\csname GW250927_173041_CWBPASTRO\endcsname{\reviewed{\text{--}}}
\expandafter\def\csname GW250929_002732_CWBPASTRO\endcsname{\reviewed{\ensuremath{>0.99}}}
\expandafter\def\csname GW250929_024108_CWBPASTRO\endcsname{\reviewed{0.62}}
\expandafter\def\csname GW251006_233717_CWBPASTRO\endcsname{\reviewed{0.05}}
\expandafter\def\csname GW251007_073016_CWBPASTRO\endcsname{\reviewed{\text{--}}}
\expandafter\def\csname GW251013_024414_CWBPASTRO\endcsname{\reviewed{\ensuremath{>0.99}}}
\expandafter\def\csname GW251014_113323_CWBPASTRO\endcsname{\reviewed{\ensuremath{>0.99}}}
\expandafter\def\csname GW251016_125505_CWBPASTRO\endcsname{\reviewed{\text{--}}}
\expandafter\def\csname GW251018_152547_CWBPASTRO\endcsname{\reviewed{\ensuremath{>0.99}}}
\expandafter\def\csname GW251021_032215_CWBPASTRO\endcsname{\reviewed{\ensuremath{>0.99}}}
\expandafter\def\csname GW251026_211605_CWBPASTRO\endcsname{\reviewed{\ensuremath{>0.99}}}
\expandafter\def\csname GW251031_185915_CWBPASTRO\endcsname{\reviewed{\ensuremath{>0.99}}}
\expandafter\def\csname GW251103_220526_CWBPASTRO\endcsname{\reviewed{\ensuremath{>0.99}}}
\expandafter\def\csname GW251105_125919_CWBPASTRO\endcsname{\reviewed{\ensuremath{>0.99}}}
\expandafter\def\csname GW251108_103243_CWBPASTRO\endcsname{\reviewed{\text{--}}}
\expandafter\def\csname GW251108_173726_CWBPASTRO\endcsname{\reviewed{0.60}}
\expandafter\def\csname GW251108_191328_CWBPASTRO\endcsname{\reviewed{\ensuremath{>0.99}}}
\expandafter\def\csname GW251110_054357_CWBPASTRO\endcsname{\reviewed{0.61}}
\expandafter\def\csname GW251116_232221_CWBPASTRO\endcsname{\reviewed{\ensuremath{>0.99}}}
\expandafter\def\csname GW251117_213833_CWBPASTRO\endcsname{\reviewed{\ensuremath{>0.99}}}
\newcommand{\CWBPASTRO}[1]{\csname #1_CWBPASTRO\endcsname}

\expandafter\def\csname GW250129_035022_CWBMEETSPASTROTHRESH\endcsname{\reviewed{}}
\expandafter\def\csname GW250129_170803_CWBMEETSPASTROTHRESH\endcsname{\reviewed{}}
\expandafter\def\csname GW250131_031041_CWBMEETSPASTROTHRESH\endcsname{\reviewed{}}
\expandafter\def\csname GW250202_184902_CWBMEETSPASTROTHRESH\endcsname{\reviewed{}}
\expandafter\def\csname GW250204_052240_CWBMEETSPASTROTHRESH\endcsname{\reviewed{}}
\expandafter\def\csname GW250204_055259_CWBMEETSPASTROTHRESH\endcsname{\reviewed{}}
\expandafter\def\csname GW250205_103541_CWBMEETSPASTROTHRESH\endcsname{\reviewed{\it }}
\expandafter\def\csname GW250205_215215_CWBMEETSPASTROTHRESH\endcsname{\reviewed{\it }}
\expandafter\def\csname GW250206_212530_CWBMEETSPASTROTHRESH\endcsname{\reviewed{}}
\expandafter\def\csname GW250207_115645_CWBMEETSPASTROTHRESH\endcsname{\reviewed{}}
\expandafter\def\csname GW250207_160944_CWBMEETSPASTROTHRESH\endcsname{\reviewed{}}
\expandafter\def\csname GW250208_035106_CWBMEETSPASTROTHRESH\endcsname{\reviewed{}}
\expandafter\def\csname GW250208_112702_CWBMEETSPASTROTHRESH\endcsname{\reviewed{}}
\expandafter\def\csname GW250209_211438_CWBMEETSPASTROTHRESH\endcsname{\reviewed{}}
\expandafter\def\csname GW250210_123213_CWBMEETSPASTROTHRESH\endcsname{\reviewed{}}
\expandafter\def\csname GW250211_022546_CWBMEETSPASTROTHRESH\endcsname{\reviewed{}}
\expandafter\def\csname GW250211_043543_CWBMEETSPASTROTHRESH\endcsname{\reviewed{}}
\expandafter\def\csname GW250213_151127_CWBMEETSPASTROTHRESH\endcsname{\reviewed{}}
\expandafter\def\csname GW250226_224838_CWBMEETSPASTROTHRESH\endcsname{\reviewed{}}
\expandafter\def\csname GW250227_001245_CWBMEETSPASTROTHRESH\endcsname{\reviewed{}}
\expandafter\def\csname GW250228_013839_CWBMEETSPASTROTHRESH\endcsname{\reviewed{}}
\expandafter\def\csname GW250304_014131_CWBMEETSPASTROTHRESH\endcsname{\reviewed{}}
\expandafter\def\csname GW250304_062245_CWBMEETSPASTROTHRESH\endcsname{\reviewed{}}
\expandafter\def\csname GW250313_022623_CWBMEETSPASTROTHRESH\endcsname{\reviewed{}}
\expandafter\def\csname GW250315_015805_CWBMEETSPASTROTHRESH\endcsname{\reviewed{}}
\expandafter\def\csname GW250319_062536_CWBMEETSPASTROTHRESH\endcsname{\reviewed{}}
\expandafter\def\csname GW250319_125814_CWBMEETSPASTROTHRESH\endcsname{\reviewed{}}
\expandafter\def\csname GW250321_024326_CWBMEETSPASTROTHRESH\endcsname{\reviewed{\it }}
\expandafter\def\csname GW250326_015406_CWBMEETSPASTROTHRESH\endcsname{\reviewed{}}
\expandafter\def\csname GW250327_015331_CWBMEETSPASTROTHRESH\endcsname{\reviewed{}}
\expandafter\def\csname GW250328_054027_CWBMEETSPASTROTHRESH\endcsname{\reviewed{}}
\expandafter\def\csname GW250331_013448_CWBMEETSPASTROTHRESH\endcsname{\reviewed{}}
\expandafter\def\csname GW250619_203353_CWBMEETSPASTROTHRESH\endcsname{\reviewed{}}
\expandafter\def\csname GW250628_182319_CWBMEETSPASTROTHRESH\endcsname{\reviewed{\it }}
\expandafter\def\csname GW250629_055036_CWBMEETSPASTROTHRESH\endcsname{\reviewed{}}
\expandafter\def\csname GW250629_121304_CWBMEETSPASTROTHRESH\endcsname{\reviewed{}}
\expandafter\def\csname GW250701_203440_CWBMEETSPASTROTHRESH\endcsname{\reviewed{}}
\expandafter\def\csname GW250701_231746_CWBMEETSPASTROTHRESH\endcsname{\reviewed{}}
\expandafter\def\csname GW250702_133200_CWBMEETSPASTROTHRESH\endcsname{\reviewed{\it }}
\expandafter\def\csname GW250704_043048_CWBMEETSPASTROTHRESH\endcsname{\reviewed{}}
\expandafter\def\csname GW250704_132820_CWBMEETSPASTROTHRESH\endcsname{\reviewed{}}
\expandafter\def\csname GW250705_162956_CWBMEETSPASTROTHRESH\endcsname{\reviewed{}}
\expandafter\def\csname GW250711_032725_CWBMEETSPASTROTHRESH\endcsname{\reviewed{}}
\expandafter\def\csname GW250711_064646_CWBMEETSPASTROTHRESH\endcsname{\reviewed{}}
\expandafter\def\csname GW250712_142532_CWBMEETSPASTROTHRESH\endcsname{\reviewed{}}
\expandafter\def\csname GW250717_090104_CWBMEETSPASTROTHRESH\endcsname{\reviewed{\it }}
\expandafter\def\csname GW250725_040944_CWBMEETSPASTROTHRESH\endcsname{\reviewed{}}
\expandafter\def\csname GW250725_042050_CWBMEETSPASTROTHRESH\endcsname{\reviewed{}}
\expandafter\def\csname GW250726_082815_CWBMEETSPASTROTHRESH\endcsname{\reviewed{}}
\expandafter\def\csname GW250727_180329_CWBMEETSPASTROTHRESH\endcsname{\reviewed{}}
\expandafter\def\csname GW250727_200148_CWBMEETSPASTROTHRESH\endcsname{\reviewed{}}
\expandafter\def\csname GW250727_220426_CWBMEETSPASTROTHRESH\endcsname{\reviewed{\it }}
\expandafter\def\csname GW250802_202512_CWBMEETSPASTROTHRESH\endcsname{\reviewed{\it }}
\expandafter\def\csname GW250802_223937_CWBMEETSPASTROTHRESH\endcsname{\reviewed{}}
\expandafter\def\csname GW250804_005531_CWBMEETSPASTROTHRESH\endcsname{\reviewed{}}
\expandafter\def\csname GW250805_134908_CWBMEETSPASTROTHRESH\endcsname{\reviewed{}}
\expandafter\def\csname GW250806_074831_CWBMEETSPASTROTHRESH\endcsname{\reviewed{}}
\expandafter\def\csname GW250810_024336_CWBMEETSPASTROTHRESH\endcsname{\reviewed{}}
\expandafter\def\csname GW250810_091103_CWBMEETSPASTROTHRESH\endcsname{\reviewed{}}
\expandafter\def\csname GW250810_142357_CWBMEETSPASTROTHRESH\endcsname{\reviewed{}}
\expandafter\def\csname GW250813_021200_CWBMEETSPASTROTHRESH\endcsname{\reviewed{}}
\expandafter\def\csname GW250815_155141_CWBMEETSPASTROTHRESH\endcsname{\reviewed{}}
\expandafter\def\csname GW250816_090243_CWBMEETSPASTROTHRESH\endcsname{\reviewed{}}
\expandafter\def\csname GW250818_020858_CWBMEETSPASTROTHRESH\endcsname{\reviewed{}}
\expandafter\def\csname GW250827_012757_CWBMEETSPASTROTHRESH\endcsname{\reviewed{}}
\expandafter\def\csname GW250827_224940_CWBMEETSPASTROTHRESH\endcsname{\reviewed{}}
\expandafter\def\csname GW250830_032709_CWBMEETSPASTROTHRESH\endcsname{\reviewed{}}
\expandafter\def\csname GW250830_102418_CWBMEETSPASTROTHRESH\endcsname{\reviewed{}}
\expandafter\def\csname GW250901_185941_CWBMEETSPASTROTHRESH\endcsname{\reviewed{\it }}
\expandafter\def\csname GW250903_191818_CWBMEETSPASTROTHRESH\endcsname{\reviewed{}}
\expandafter\def\csname GW250904_033307_CWBMEETSPASTROTHRESH\endcsname{\reviewed{}}
\expandafter\def\csname GW250904_102208_CWBMEETSPASTROTHRESH\endcsname{\reviewed{}}
\expandafter\def\csname GW250904_134952_CWBMEETSPASTROTHRESH\endcsname{\reviewed{}}
\expandafter\def\csname GW250906_122359_CWBMEETSPASTROTHRESH\endcsname{\reviewed{}}
\expandafter\def\csname GW250908_143428_CWBMEETSPASTROTHRESH\endcsname{\reviewed{}}
\expandafter\def\csname GW250911_074639_CWBMEETSPASTROTHRESH\endcsname{\reviewed{}}
\expandafter\def\csname GW250912_064008_CWBMEETSPASTROTHRESH\endcsname{\reviewed{}}
\expandafter\def\csname GW250912_200417_CWBMEETSPASTROTHRESH\endcsname{\reviewed{}}
\expandafter\def\csname GW250917_132154_CWBMEETSPASTROTHRESH\endcsname{\reviewed{}}
\expandafter\def\csname GW250926_021111_CWBMEETSPASTROTHRESH\endcsname{\reviewed{}}
\expandafter\def\csname GW250927_152448_CWBMEETSPASTROTHRESH\endcsname{\reviewed{\it }}
\expandafter\def\csname GW250927_173041_CWBMEETSPASTROTHRESH\endcsname{\reviewed{}}
\expandafter\def\csname GW250929_002732_CWBMEETSPASTROTHRESH\endcsname{\reviewed{}}
\expandafter\def\csname GW250929_024108_CWBMEETSPASTROTHRESH\endcsname{\reviewed{}}
\expandafter\def\csname GW251006_233717_CWBMEETSPASTROTHRESH\endcsname{\reviewed{\it }}
\expandafter\def\csname GW251007_073016_CWBMEETSPASTROTHRESH\endcsname{\reviewed{}}
\expandafter\def\csname GW251013_024414_CWBMEETSPASTROTHRESH\endcsname{\reviewed{}}
\expandafter\def\csname GW251014_113323_CWBMEETSPASTROTHRESH\endcsname{\reviewed{}}
\expandafter\def\csname GW251016_125505_CWBMEETSPASTROTHRESH\endcsname{\reviewed{}}
\expandafter\def\csname GW251018_152547_CWBMEETSPASTROTHRESH\endcsname{\reviewed{}}
\expandafter\def\csname GW251021_032215_CWBMEETSPASTROTHRESH\endcsname{\reviewed{}}
\expandafter\def\csname GW251026_211605_CWBMEETSPASTROTHRESH\endcsname{\reviewed{}}
\expandafter\def\csname GW251031_185915_CWBMEETSPASTROTHRESH\endcsname{\reviewed{}}
\expandafter\def\csname GW251103_220526_CWBMEETSPASTROTHRESH\endcsname{\reviewed{}}
\expandafter\def\csname GW251105_125919_CWBMEETSPASTROTHRESH\endcsname{\reviewed{}}
\expandafter\def\csname GW251108_103243_CWBMEETSPASTROTHRESH\endcsname{\reviewed{}}
\expandafter\def\csname GW251108_173726_CWBMEETSPASTROTHRESH\endcsname{\reviewed{}}
\expandafter\def\csname GW251108_191328_CWBMEETSPASTROTHRESH\endcsname{\reviewed{}}
\expandafter\def\csname GW251110_054357_CWBMEETSPASTROTHRESH\endcsname{\reviewed{}}
\expandafter\def\csname GW251116_232221_CWBMEETSPASTROTHRESH\endcsname{\reviewed{}}
\expandafter\def\csname GW251117_213833_CWBMEETSPASTROTHRESH\endcsname{\reviewed{}}

\expandafter\def\csname GW250129_035022_CWBPBBH\endcsname{\reviewed{0.53}}
\expandafter\def\csname GW250129_170803_CWBPBBH\endcsname{\reviewed{\text{--}}}
\expandafter\def\csname GW250131_031041_CWBPBBH\endcsname{\reviewed{\text{--}}}
\expandafter\def\csname GW250202_184902_CWBPBBH\endcsname{\reviewed{\text{--}}}
\expandafter\def\csname GW250204_052240_CWBPBBH\endcsname{\reviewed{\text{--}}}
\expandafter\def\csname GW250204_055259_CWBPBBH\endcsname{\reviewed{\ensuremath{>0.99}}}
\expandafter\def\csname GW250205_103541_CWBPBBH\endcsname{\reviewed{0.03}}
\expandafter\def\csname GW250205_215215_CWBPBBH\endcsname{\reviewed{0.39}}
\expandafter\def\csname GW250206_212530_CWBPBBH\endcsname{\reviewed{\text{--}}}
\expandafter\def\csname GW250207_115645_CWBPBBH\endcsname{\reviewed{\text{--}}}
\expandafter\def\csname GW250207_160944_CWBPBBH\endcsname{\reviewed{0.62}}
\expandafter\def\csname GW250208_035106_CWBPBBH\endcsname{\reviewed{\text{--}}}
\expandafter\def\csname GW250208_112702_CWBPBBH\endcsname{\reviewed{0.92}}
\expandafter\def\csname GW250209_211438_CWBPBBH\endcsname{\reviewed{\text{--}}}
\expandafter\def\csname GW250210_123213_CWBPBBH\endcsname{\reviewed{\text{--}}}
\expandafter\def\csname GW250211_022546_CWBPBBH\endcsname{\reviewed{0.62}}
\expandafter\def\csname GW250211_043543_CWBPBBH\endcsname{\reviewed{0.81}}
\expandafter\def\csname GW250213_151127_CWBPBBH\endcsname{\reviewed{\text{--}}}
\expandafter\def\csname GW250226_224838_CWBPBBH\endcsname{\reviewed{\ensuremath{>0.99}}}
\expandafter\def\csname GW250227_001245_CWBPBBH\endcsname{\reviewed{\text{--}}}
\expandafter\def\csname GW250228_013839_CWBPBBH\endcsname{\reviewed{\text{--}}}
\expandafter\def\csname GW250304_014131_CWBPBBH\endcsname{\reviewed{\text{--}}}
\expandafter\def\csname GW250304_062245_CWBPBBH\endcsname{\reviewed{\text{--}}}
\expandafter\def\csname GW250313_022623_CWBPBBH\endcsname{\reviewed{\text{--}}}
\expandafter\def\csname GW250315_015805_CWBPBBH\endcsname{\reviewed{\text{--}}}
\expandafter\def\csname GW250319_062536_CWBPBBH\endcsname{\reviewed{\text{--}}}
\expandafter\def\csname GW250319_125814_CWBPBBH\endcsname{\reviewed{\text{--}}}
\expandafter\def\csname GW250321_024326_CWBPBBH\endcsname{\reviewed{0.10}}
\expandafter\def\csname GW250326_015406_CWBPBBH\endcsname{\reviewed{\ensuremath{>0.99}}}
\expandafter\def\csname GW250327_015331_CWBPBBH\endcsname{\reviewed{\text{--}}}
\expandafter\def\csname GW250328_054027_CWBPBBH\endcsname{\reviewed{\ensuremath{>0.99}}}
\expandafter\def\csname GW250331_013448_CWBPBBH\endcsname{\reviewed{\ensuremath{>0.99}}}
\expandafter\def\csname GW250619_203353_CWBPBBH\endcsname{\reviewed{\text{--}}}
\expandafter\def\csname GW250628_182319_CWBPBBH\endcsname{\reviewed{0.07}}
\expandafter\def\csname GW250629_055036_CWBPBBH\endcsname{\reviewed{\ensuremath{>0.99}}}
\expandafter\def\csname GW250629_121304_CWBPBBH\endcsname{\reviewed{\ensuremath{>0.99}}}
\expandafter\def\csname GW250701_203440_CWBPBBH\endcsname{\reviewed{\text{--}}}
\expandafter\def\csname GW250701_231746_CWBPBBH\endcsname{\reviewed{\text{--}}}
\expandafter\def\csname GW250702_133200_CWBPBBH\endcsname{\reviewed{0.31}}
\expandafter\def\csname GW250704_043048_CWBPBBH\endcsname{\reviewed{0.83}}
\expandafter\def\csname GW250704_132820_CWBPBBH\endcsname{\reviewed{0.52}}
\expandafter\def\csname GW250705_162956_CWBPBBH\endcsname{\reviewed{\text{--}}}
\expandafter\def\csname GW250711_032725_CWBPBBH\endcsname{\reviewed{0.56}}
\expandafter\def\csname GW250711_064646_CWBPBBH\endcsname{\reviewed{0.55}}
\expandafter\def\csname GW250712_142532_CWBPBBH\endcsname{\reviewed{\ensuremath{>0.99}}}
\expandafter\def\csname GW250717_090104_CWBPBBH\endcsname{\reviewed{0.44}}
\expandafter\def\csname GW250725_040944_CWBPBBH\endcsname{\reviewed{\text{--}}}
\expandafter\def\csname GW250725_042050_CWBPBBH\endcsname{\reviewed{0.87}}
\expandafter\def\csname GW250726_082815_CWBPBBH\endcsname{\reviewed{\ensuremath{>0.99}}}
\expandafter\def\csname GW250727_180329_CWBPBBH\endcsname{\reviewed{\ensuremath{>0.99}}}
\expandafter\def\csname GW250727_200148_CWBPBBH\endcsname{\reviewed{\ensuremath{>0.99}}}
\expandafter\def\csname GW250727_220426_CWBPBBH\endcsname{\reviewed{\ensuremath{<0.01}}}
\expandafter\def\csname GW250802_202512_CWBPBBH\endcsname{\reviewed{0.02}}
\expandafter\def\csname GW250802_223937_CWBPBBH\endcsname{\reviewed{\text{--}}}
\expandafter\def\csname GW250804_005531_CWBPBBH\endcsname{\reviewed{\text{--}}}
\expandafter\def\csname GW250805_134908_CWBPBBH\endcsname{\reviewed{\text{--}}}
\expandafter\def\csname GW250806_074831_CWBPBBH\endcsname{\reviewed{\text{--}}}
\expandafter\def\csname GW250810_024336_CWBPBBH\endcsname{\reviewed{\text{--}}}
\expandafter\def\csname GW250810_091103_CWBPBBH\endcsname{\reviewed{\text{--}}}
\expandafter\def\csname GW250810_142357_CWBPBBH\endcsname{\reviewed{\text{--}}}
\expandafter\def\csname GW250813_021200_CWBPBBH\endcsname{\reviewed{\ensuremath{>0.99}}}
\expandafter\def\csname GW250815_155141_CWBPBBH\endcsname{\reviewed{0.60}}
\expandafter\def\csname GW250816_090243_CWBPBBH\endcsname{\reviewed{\text{--}}}
\expandafter\def\csname GW250818_020858_CWBPBBH\endcsname{\reviewed{\text{--}}}
\expandafter\def\csname GW250827_012757_CWBPBBH\endcsname{\reviewed{\ensuremath{>0.99}}}
\expandafter\def\csname GW250827_224940_CWBPBBH\endcsname{\reviewed{\text{--}}}
\expandafter\def\csname GW250830_032709_CWBPBBH\endcsname{\reviewed{\ensuremath{>0.99}}}
\expandafter\def\csname GW250830_102418_CWBPBBH\endcsname{\reviewed{\ensuremath{>0.99}}}
\expandafter\def\csname GW250901_185941_CWBPBBH\endcsname{\reviewed{0.22}}
\expandafter\def\csname GW250903_191818_CWBPBBH\endcsname{\reviewed{\text{--}}}
\expandafter\def\csname GW250904_033307_CWBPBBH\endcsname{\reviewed{\ensuremath{>0.99}}}
\expandafter\def\csname GW250904_102208_CWBPBBH\endcsname{\reviewed{\ensuremath{>0.99}}}
\expandafter\def\csname GW250904_134952_CWBPBBH\endcsname{\reviewed{\ensuremath{>0.99}}}
\expandafter\def\csname GW250906_122359_CWBPBBH\endcsname{\reviewed{0.50}}
\expandafter\def\csname GW250908_143428_CWBPBBH\endcsname{\reviewed{\text{--}}}
\expandafter\def\csname GW250911_074639_CWBPBBH\endcsname{\reviewed{\text{--}}}
\expandafter\def\csname GW250912_064008_CWBPBBH\endcsname{\reviewed{\text{--}}}
\expandafter\def\csname GW250912_200417_CWBPBBH\endcsname{\reviewed{\text{--}}}
\expandafter\def\csname GW250917_132154_CWBPBBH\endcsname{\reviewed{\text{--}}}
\expandafter\def\csname GW250926_021111_CWBPBBH\endcsname{\reviewed{\text{--}}}
\expandafter\def\csname GW250927_152448_CWBPBBH\endcsname{\reviewed{0.06}}
\expandafter\def\csname GW250927_173041_CWBPBBH\endcsname{\reviewed{\text{--}}}
\expandafter\def\csname GW250929_002732_CWBPBBH\endcsname{\reviewed{\ensuremath{>0.99}}}
\expandafter\def\csname GW250929_024108_CWBPBBH\endcsname{\reviewed{0.62}}
\expandafter\def\csname GW251006_233717_CWBPBBH\endcsname{\reviewed{0.05}}
\expandafter\def\csname GW251007_073016_CWBPBBH\endcsname{\reviewed{\text{--}}}
\expandafter\def\csname GW251013_024414_CWBPBBH\endcsname{\reviewed{\ensuremath{>0.99}}}
\expandafter\def\csname GW251014_113323_CWBPBBH\endcsname{\reviewed{\ensuremath{>0.99}}}
\expandafter\def\csname GW251016_125505_CWBPBBH\endcsname{\reviewed{\text{--}}}
\expandafter\def\csname GW251018_152547_CWBPBBH\endcsname{\reviewed{\ensuremath{>0.99}}}
\expandafter\def\csname GW251021_032215_CWBPBBH\endcsname{\reviewed{\ensuremath{>0.99}}}
\expandafter\def\csname GW251026_211605_CWBPBBH\endcsname{\reviewed{\ensuremath{>0.99}}}
\expandafter\def\csname GW251031_185915_CWBPBBH\endcsname{\reviewed{\ensuremath{>0.99}}}
\expandafter\def\csname GW251103_220526_CWBPBBH\endcsname{\reviewed{\ensuremath{>0.99}}}
\expandafter\def\csname GW251105_125919_CWBPBBH\endcsname{\reviewed{\ensuremath{>0.99}}}
\expandafter\def\csname GW251108_103243_CWBPBBH\endcsname{\reviewed{\text{--}}}
\expandafter\def\csname GW251108_173726_CWBPBBH\endcsname{\reviewed{0.60}}
\expandafter\def\csname GW251108_191328_CWBPBBH\endcsname{\reviewed{\ensuremath{>0.99}}}
\expandafter\def\csname GW251110_054357_CWBPBBH\endcsname{\reviewed{0.61}}
\expandafter\def\csname GW251116_232221_CWBPBBH\endcsname{\reviewed{\ensuremath{>0.99}}}
\expandafter\def\csname GW251117_213833_CWBPBBH\endcsname{\reviewed{\ensuremath{>0.99}}}

\expandafter\def\csname GW250129_035022_CWBPBNS\endcsname{\reviewed{\ensuremath{<0.01}}}
\expandafter\def\csname GW250129_170803_CWBPBNS\endcsname{\reviewed{\text{--}}}
\expandafter\def\csname GW250131_031041_CWBPBNS\endcsname{\reviewed{\text{--}}}
\expandafter\def\csname GW250202_184902_CWBPBNS\endcsname{\reviewed{\text{--}}}
\expandafter\def\csname GW250204_052240_CWBPBNS\endcsname{\reviewed{\text{--}}}
\expandafter\def\csname GW250204_055259_CWBPBNS\endcsname{\reviewed{\ensuremath{<0.01}}}
\expandafter\def\csname GW250205_103541_CWBPBNS\endcsname{\reviewed{\ensuremath{<0.01}}}
\expandafter\def\csname GW250205_215215_CWBPBNS\endcsname{\reviewed{\ensuremath{<0.01}}}
\expandafter\def\csname GW250206_212530_CWBPBNS\endcsname{\reviewed{\text{--}}}
\expandafter\def\csname GW250207_115645_CWBPBNS\endcsname{\reviewed{\text{--}}}
\expandafter\def\csname GW250207_160944_CWBPBNS\endcsname{\reviewed{\ensuremath{<0.01}}}
\expandafter\def\csname GW250208_035106_CWBPBNS\endcsname{\reviewed{\text{--}}}
\expandafter\def\csname GW250208_112702_CWBPBNS\endcsname{\reviewed{\ensuremath{<0.01}}}
\expandafter\def\csname GW250209_211438_CWBPBNS\endcsname{\reviewed{\text{--}}}
\expandafter\def\csname GW250210_123213_CWBPBNS\endcsname{\reviewed{\text{--}}}
\expandafter\def\csname GW250211_022546_CWBPBNS\endcsname{\reviewed{\ensuremath{<0.01}}}
\expandafter\def\csname GW250211_043543_CWBPBNS\endcsname{\reviewed{\ensuremath{<0.01}}}
\expandafter\def\csname GW250213_151127_CWBPBNS\endcsname{\reviewed{\text{--}}}
\expandafter\def\csname GW250226_224838_CWBPBNS\endcsname{\reviewed{\ensuremath{<0.01}}}
\expandafter\def\csname GW250227_001245_CWBPBNS\endcsname{\reviewed{\text{--}}}
\expandafter\def\csname GW250228_013839_CWBPBNS\endcsname{\reviewed{\text{--}}}
\expandafter\def\csname GW250304_014131_CWBPBNS\endcsname{\reviewed{\text{--}}}
\expandafter\def\csname GW250304_062245_CWBPBNS\endcsname{\reviewed{\text{--}}}
\expandafter\def\csname GW250313_022623_CWBPBNS\endcsname{\reviewed{\text{--}}}
\expandafter\def\csname GW250315_015805_CWBPBNS\endcsname{\reviewed{\text{--}}}
\expandafter\def\csname GW250319_062536_CWBPBNS\endcsname{\reviewed{\text{--}}}
\expandafter\def\csname GW250319_125814_CWBPBNS\endcsname{\reviewed{\text{--}}}
\expandafter\def\csname GW250321_024326_CWBPBNS\endcsname{\reviewed{\ensuremath{<0.01}}}
\expandafter\def\csname GW250326_015406_CWBPBNS\endcsname{\reviewed{\ensuremath{<0.01}}}
\expandafter\def\csname GW250327_015331_CWBPBNS\endcsname{\reviewed{\text{--}}}
\expandafter\def\csname GW250328_054027_CWBPBNS\endcsname{\reviewed{\ensuremath{<0.01}}}
\expandafter\def\csname GW250331_013448_CWBPBNS\endcsname{\reviewed{\ensuremath{<0.01}}}
\expandafter\def\csname GW250619_203353_CWBPBNS\endcsname{\reviewed{\text{--}}}
\expandafter\def\csname GW250628_182319_CWBPBNS\endcsname{\reviewed{\ensuremath{<0.01}}}
\expandafter\def\csname GW250629_055036_CWBPBNS\endcsname{\reviewed{\ensuremath{<0.01}}}
\expandafter\def\csname GW250629_121304_CWBPBNS\endcsname{\reviewed{\ensuremath{<0.01}}}
\expandafter\def\csname GW250701_203440_CWBPBNS\endcsname{\reviewed{\text{--}}}
\expandafter\def\csname GW250701_231746_CWBPBNS\endcsname{\reviewed{\text{--}}}
\expandafter\def\csname GW250702_133200_CWBPBNS\endcsname{\reviewed{\ensuremath{<0.01}}}
\expandafter\def\csname GW250704_043048_CWBPBNS\endcsname{\reviewed{\ensuremath{<0.01}}}
\expandafter\def\csname GW250704_132820_CWBPBNS\endcsname{\reviewed{\ensuremath{<0.01}}}
\expandafter\def\csname GW250705_162956_CWBPBNS\endcsname{\reviewed{\text{--}}}
\expandafter\def\csname GW250711_032725_CWBPBNS\endcsname{\reviewed{\ensuremath{<0.01}}}
\expandafter\def\csname GW250711_064646_CWBPBNS\endcsname{\reviewed{\ensuremath{<0.01}}}
\expandafter\def\csname GW250712_142532_CWBPBNS\endcsname{\reviewed{\ensuremath{<0.01}}}
\expandafter\def\csname GW250717_090104_CWBPBNS\endcsname{\reviewed{\ensuremath{<0.01}}}
\expandafter\def\csname GW250725_040944_CWBPBNS\endcsname{\reviewed{\text{--}}}
\expandafter\def\csname GW250725_042050_CWBPBNS\endcsname{\reviewed{\ensuremath{<0.01}}}
\expandafter\def\csname GW250726_082815_CWBPBNS\endcsname{\reviewed{\ensuremath{<0.01}}}
\expandafter\def\csname GW250727_180329_CWBPBNS\endcsname{\reviewed{\ensuremath{<0.01}}}
\expandafter\def\csname GW250727_200148_CWBPBNS\endcsname{\reviewed{\ensuremath{<0.01}}}
\expandafter\def\csname GW250727_220426_CWBPBNS\endcsname{\reviewed{\ensuremath{<0.01}}}
\expandafter\def\csname GW250802_202512_CWBPBNS\endcsname{\reviewed{\ensuremath{<0.01}}}
\expandafter\def\csname GW250802_223937_CWBPBNS\endcsname{\reviewed{\text{--}}}
\expandafter\def\csname GW250804_005531_CWBPBNS\endcsname{\reviewed{\text{--}}}
\expandafter\def\csname GW250805_134908_CWBPBNS\endcsname{\reviewed{\text{--}}}
\expandafter\def\csname GW250806_074831_CWBPBNS\endcsname{\reviewed{\text{--}}}
\expandafter\def\csname GW250810_024336_CWBPBNS\endcsname{\reviewed{\text{--}}}
\expandafter\def\csname GW250810_091103_CWBPBNS\endcsname{\reviewed{\text{--}}}
\expandafter\def\csname GW250810_142357_CWBPBNS\endcsname{\reviewed{\text{--}}}
\expandafter\def\csname GW250813_021200_CWBPBNS\endcsname{\reviewed{\ensuremath{<0.01}}}
\expandafter\def\csname GW250815_155141_CWBPBNS\endcsname{\reviewed{\ensuremath{<0.01}}}
\expandafter\def\csname GW250816_090243_CWBPBNS\endcsname{\reviewed{\text{--}}}
\expandafter\def\csname GW250818_020858_CWBPBNS\endcsname{\reviewed{\text{--}}}
\expandafter\def\csname GW250827_012757_CWBPBNS\endcsname{\reviewed{\ensuremath{<0.01}}}
\expandafter\def\csname GW250827_224940_CWBPBNS\endcsname{\reviewed{\text{--}}}
\expandafter\def\csname GW250830_032709_CWBPBNS\endcsname{\reviewed{\ensuremath{<0.01}}}
\expandafter\def\csname GW250830_102418_CWBPBNS\endcsname{\reviewed{\ensuremath{<0.01}}}
\expandafter\def\csname GW250901_185941_CWBPBNS\endcsname{\reviewed{\ensuremath{<0.01}}}
\expandafter\def\csname GW250903_191818_CWBPBNS\endcsname{\reviewed{\text{--}}}
\expandafter\def\csname GW250904_033307_CWBPBNS\endcsname{\reviewed{\ensuremath{<0.01}}}
\expandafter\def\csname GW250904_102208_CWBPBNS\endcsname{\reviewed{\ensuremath{<0.01}}}
\expandafter\def\csname GW250904_134952_CWBPBNS\endcsname{\reviewed{\ensuremath{<0.01}}}
\expandafter\def\csname GW250906_122359_CWBPBNS\endcsname{\reviewed{\ensuremath{<0.01}}}
\expandafter\def\csname GW250908_143428_CWBPBNS\endcsname{\reviewed{\text{--}}}
\expandafter\def\csname GW250911_074639_CWBPBNS\endcsname{\reviewed{\text{--}}}
\expandafter\def\csname GW250912_064008_CWBPBNS\endcsname{\reviewed{\text{--}}}
\expandafter\def\csname GW250912_200417_CWBPBNS\endcsname{\reviewed{\text{--}}}
\expandafter\def\csname GW250917_132154_CWBPBNS\endcsname{\reviewed{\text{--}}}
\expandafter\def\csname GW250926_021111_CWBPBNS\endcsname{\reviewed{\text{--}}}
\expandafter\def\csname GW250927_152448_CWBPBNS\endcsname{\reviewed{\ensuremath{<0.01}}}
\expandafter\def\csname GW250927_173041_CWBPBNS\endcsname{\reviewed{\text{--}}}
\expandafter\def\csname GW250929_002732_CWBPBNS\endcsname{\reviewed{\ensuremath{<0.01}}}
\expandafter\def\csname GW250929_024108_CWBPBNS\endcsname{\reviewed{\ensuremath{<0.01}}}
\expandafter\def\csname GW251006_233717_CWBPBNS\endcsname{\reviewed{\ensuremath{<0.01}}}
\expandafter\def\csname GW251007_073016_CWBPBNS\endcsname{\reviewed{\text{--}}}
\expandafter\def\csname GW251013_024414_CWBPBNS\endcsname{\reviewed{\ensuremath{<0.01}}}
\expandafter\def\csname GW251014_113323_CWBPBNS\endcsname{\reviewed{\ensuremath{<0.01}}}
\expandafter\def\csname GW251016_125505_CWBPBNS\endcsname{\reviewed{\text{--}}}
\expandafter\def\csname GW251018_152547_CWBPBNS\endcsname{\reviewed{\ensuremath{<0.01}}}
\expandafter\def\csname GW251021_032215_CWBPBNS\endcsname{\reviewed{\ensuremath{<0.01}}}
\expandafter\def\csname GW251026_211605_CWBPBNS\endcsname{\reviewed{\ensuremath{<0.01}}}
\expandafter\def\csname GW251031_185915_CWBPBNS\endcsname{\reviewed{\ensuremath{<0.01}}}
\expandafter\def\csname GW251103_220526_CWBPBNS\endcsname{\reviewed{\ensuremath{<0.01}}}
\expandafter\def\csname GW251105_125919_CWBPBNS\endcsname{\reviewed{\ensuremath{<0.01}}}
\expandafter\def\csname GW251108_103243_CWBPBNS\endcsname{\reviewed{\text{--}}}
\expandafter\def\csname GW251108_173726_CWBPBNS\endcsname{\reviewed{\ensuremath{<0.01}}}
\expandafter\def\csname GW251108_191328_CWBPBNS\endcsname{\reviewed{\ensuremath{<0.01}}}
\expandafter\def\csname GW251110_054357_CWBPBNS\endcsname{\reviewed{\ensuremath{<0.01}}}
\expandafter\def\csname GW251116_232221_CWBPBNS\endcsname{\reviewed{\ensuremath{<0.01}}}
\expandafter\def\csname GW251117_213833_CWBPBNS\endcsname{\reviewed{\ensuremath{<0.01}}}

\expandafter\def\csname GW250129_035022_CWBPNSBH\endcsname{\reviewed{\ensuremath{<0.01}}}
\expandafter\def\csname GW250129_170803_CWBPNSBH\endcsname{\reviewed{\text{--}}}
\expandafter\def\csname GW250131_031041_CWBPNSBH\endcsname{\reviewed{\text{--}}}
\expandafter\def\csname GW250202_184902_CWBPNSBH\endcsname{\reviewed{\text{--}}}
\expandafter\def\csname GW250204_052240_CWBPNSBH\endcsname{\reviewed{\text{--}}}
\expandafter\def\csname GW250204_055259_CWBPNSBH\endcsname{\reviewed{\ensuremath{<0.01}}}
\expandafter\def\csname GW250205_103541_CWBPNSBH\endcsname{\reviewed{\ensuremath{<0.01}}}
\expandafter\def\csname GW250205_215215_CWBPNSBH\endcsname{\reviewed{\ensuremath{<0.01}}}
\expandafter\def\csname GW250206_212530_CWBPNSBH\endcsname{\reviewed{\text{--}}}
\expandafter\def\csname GW250207_115645_CWBPNSBH\endcsname{\reviewed{\text{--}}}
\expandafter\def\csname GW250207_160944_CWBPNSBH\endcsname{\reviewed{\ensuremath{<0.01}}}
\expandafter\def\csname GW250208_035106_CWBPNSBH\endcsname{\reviewed{\text{--}}}
\expandafter\def\csname GW250208_112702_CWBPNSBH\endcsname{\reviewed{\ensuremath{<0.01}}}
\expandafter\def\csname GW250209_211438_CWBPNSBH\endcsname{\reviewed{\text{--}}}
\expandafter\def\csname GW250210_123213_CWBPNSBH\endcsname{\reviewed{\text{--}}}
\expandafter\def\csname GW250211_022546_CWBPNSBH\endcsname{\reviewed{\ensuremath{<0.01}}}
\expandafter\def\csname GW250211_043543_CWBPNSBH\endcsname{\reviewed{\ensuremath{<0.01}}}
\expandafter\def\csname GW250213_151127_CWBPNSBH\endcsname{\reviewed{\text{--}}}
\expandafter\def\csname GW250226_224838_CWBPNSBH\endcsname{\reviewed{\ensuremath{<0.01}}}
\expandafter\def\csname GW250227_001245_CWBPNSBH\endcsname{\reviewed{\text{--}}}
\expandafter\def\csname GW250228_013839_CWBPNSBH\endcsname{\reviewed{\text{--}}}
\expandafter\def\csname GW250304_014131_CWBPNSBH\endcsname{\reviewed{\text{--}}}
\expandafter\def\csname GW250304_062245_CWBPNSBH\endcsname{\reviewed{\text{--}}}
\expandafter\def\csname GW250313_022623_CWBPNSBH\endcsname{\reviewed{\text{--}}}
\expandafter\def\csname GW250315_015805_CWBPNSBH\endcsname{\reviewed{\text{--}}}
\expandafter\def\csname GW250319_062536_CWBPNSBH\endcsname{\reviewed{\text{--}}}
\expandafter\def\csname GW250319_125814_CWBPNSBH\endcsname{\reviewed{\text{--}}}
\expandafter\def\csname GW250321_024326_CWBPNSBH\endcsname{\reviewed{\ensuremath{<0.01}}}
\expandafter\def\csname GW250326_015406_CWBPNSBH\endcsname{\reviewed{\ensuremath{<0.01}}}
\expandafter\def\csname GW250327_015331_CWBPNSBH\endcsname{\reviewed{\text{--}}}
\expandafter\def\csname GW250328_054027_CWBPNSBH\endcsname{\reviewed{\ensuremath{<0.01}}}
\expandafter\def\csname GW250331_013448_CWBPNSBH\endcsname{\reviewed{\ensuremath{<0.01}}}
\expandafter\def\csname GW250619_203353_CWBPNSBH\endcsname{\reviewed{\text{--}}}
\expandafter\def\csname GW250628_182319_CWBPNSBH\endcsname{\reviewed{\ensuremath{<0.01}}}
\expandafter\def\csname GW250629_055036_CWBPNSBH\endcsname{\reviewed{\ensuremath{<0.01}}}
\expandafter\def\csname GW250629_121304_CWBPNSBH\endcsname{\reviewed{\ensuremath{<0.01}}}
\expandafter\def\csname GW250701_203440_CWBPNSBH\endcsname{\reviewed{\text{--}}}
\expandafter\def\csname GW250701_231746_CWBPNSBH\endcsname{\reviewed{\text{--}}}
\expandafter\def\csname GW250702_133200_CWBPNSBH\endcsname{\reviewed{\ensuremath{<0.01}}}
\expandafter\def\csname GW250704_043048_CWBPNSBH\endcsname{\reviewed{\ensuremath{<0.01}}}
\expandafter\def\csname GW250704_132820_CWBPNSBH\endcsname{\reviewed{\ensuremath{<0.01}}}
\expandafter\def\csname GW250705_162956_CWBPNSBH\endcsname{\reviewed{\text{--}}}
\expandafter\def\csname GW250711_032725_CWBPNSBH\endcsname{\reviewed{\ensuremath{<0.01}}}
\expandafter\def\csname GW250711_064646_CWBPNSBH\endcsname{\reviewed{\ensuremath{<0.01}}}
\expandafter\def\csname GW250712_142532_CWBPNSBH\endcsname{\reviewed{\ensuremath{<0.01}}}
\expandafter\def\csname GW250717_090104_CWBPNSBH\endcsname{\reviewed{\ensuremath{<0.01}}}
\expandafter\def\csname GW250725_040944_CWBPNSBH\endcsname{\reviewed{\text{--}}}
\expandafter\def\csname GW250725_042050_CWBPNSBH\endcsname{\reviewed{\ensuremath{<0.01}}}
\expandafter\def\csname GW250726_082815_CWBPNSBH\endcsname{\reviewed{\ensuremath{<0.01}}}
\expandafter\def\csname GW250727_180329_CWBPNSBH\endcsname{\reviewed{\ensuremath{<0.01}}}
\expandafter\def\csname GW250727_200148_CWBPNSBH\endcsname{\reviewed{\ensuremath{<0.01}}}
\expandafter\def\csname GW250727_220426_CWBPNSBH\endcsname{\reviewed{\ensuremath{<0.01}}}
\expandafter\def\csname GW250802_202512_CWBPNSBH\endcsname{\reviewed{\ensuremath{<0.01}}}
\expandafter\def\csname GW250802_223937_CWBPNSBH\endcsname{\reviewed{\text{--}}}
\expandafter\def\csname GW250804_005531_CWBPNSBH\endcsname{\reviewed{\text{--}}}
\expandafter\def\csname GW250805_134908_CWBPNSBH\endcsname{\reviewed{\text{--}}}
\expandafter\def\csname GW250806_074831_CWBPNSBH\endcsname{\reviewed{\text{--}}}
\expandafter\def\csname GW250810_024336_CWBPNSBH\endcsname{\reviewed{\text{--}}}
\expandafter\def\csname GW250810_091103_CWBPNSBH\endcsname{\reviewed{\text{--}}}
\expandafter\def\csname GW250810_142357_CWBPNSBH\endcsname{\reviewed{\text{--}}}
\expandafter\def\csname GW250813_021200_CWBPNSBH\endcsname{\reviewed{\ensuremath{<0.01}}}
\expandafter\def\csname GW250815_155141_CWBPNSBH\endcsname{\reviewed{\ensuremath{<0.01}}}
\expandafter\def\csname GW250816_090243_CWBPNSBH\endcsname{\reviewed{\text{--}}}
\expandafter\def\csname GW250818_020858_CWBPNSBH\endcsname{\reviewed{\text{--}}}
\expandafter\def\csname GW250827_012757_CWBPNSBH\endcsname{\reviewed{\ensuremath{<0.01}}}
\expandafter\def\csname GW250827_224940_CWBPNSBH\endcsname{\reviewed{\text{--}}}
\expandafter\def\csname GW250830_032709_CWBPNSBH\endcsname{\reviewed{\ensuremath{<0.01}}}
\expandafter\def\csname GW250830_102418_CWBPNSBH\endcsname{\reviewed{\ensuremath{<0.01}}}
\expandafter\def\csname GW250901_185941_CWBPNSBH\endcsname{\reviewed{\ensuremath{<0.01}}}
\expandafter\def\csname GW250903_191818_CWBPNSBH\endcsname{\reviewed{\text{--}}}
\expandafter\def\csname GW250904_033307_CWBPNSBH\endcsname{\reviewed{\ensuremath{<0.01}}}
\expandafter\def\csname GW250904_102208_CWBPNSBH\endcsname{\reviewed{\ensuremath{<0.01}}}
\expandafter\def\csname GW250904_134952_CWBPNSBH\endcsname{\reviewed{\ensuremath{<0.01}}}
\expandafter\def\csname GW250906_122359_CWBPNSBH\endcsname{\reviewed{\ensuremath{<0.01}}}
\expandafter\def\csname GW250908_143428_CWBPNSBH\endcsname{\reviewed{\text{--}}}
\expandafter\def\csname GW250911_074639_CWBPNSBH\endcsname{\reviewed{\text{--}}}
\expandafter\def\csname GW250912_064008_CWBPNSBH\endcsname{\reviewed{\text{--}}}
\expandafter\def\csname GW250912_200417_CWBPNSBH\endcsname{\reviewed{\text{--}}}
\expandafter\def\csname GW250917_132154_CWBPNSBH\endcsname{\reviewed{\text{--}}}
\expandafter\def\csname GW250926_021111_CWBPNSBH\endcsname{\reviewed{\text{--}}}
\expandafter\def\csname GW250927_152448_CWBPNSBH\endcsname{\reviewed{\ensuremath{<0.01}}}
\expandafter\def\csname GW250927_173041_CWBPNSBH\endcsname{\reviewed{\text{--}}}
\expandafter\def\csname GW250929_002732_CWBPNSBH\endcsname{\reviewed{\ensuremath{<0.01}}}
\expandafter\def\csname GW250929_024108_CWBPNSBH\endcsname{\reviewed{\ensuremath{<0.01}}}
\expandafter\def\csname GW251006_233717_CWBPNSBH\endcsname{\reviewed{\ensuremath{<0.01}}}
\expandafter\def\csname GW251007_073016_CWBPNSBH\endcsname{\reviewed{\text{--}}}
\expandafter\def\csname GW251013_024414_CWBPNSBH\endcsname{\reviewed{\ensuremath{<0.01}}}
\expandafter\def\csname GW251014_113323_CWBPNSBH\endcsname{\reviewed{\ensuremath{<0.01}}}
\expandafter\def\csname GW251016_125505_CWBPNSBH\endcsname{\reviewed{\text{--}}}
\expandafter\def\csname GW251018_152547_CWBPNSBH\endcsname{\reviewed{\ensuremath{<0.01}}}
\expandafter\def\csname GW251021_032215_CWBPNSBH\endcsname{\reviewed{\ensuremath{<0.01}}}
\expandafter\def\csname GW251026_211605_CWBPNSBH\endcsname{\reviewed{\ensuremath{<0.01}}}
\expandafter\def\csname GW251031_185915_CWBPNSBH\endcsname{\reviewed{\ensuremath{<0.01}}}
\expandafter\def\csname GW251103_220526_CWBPNSBH\endcsname{\reviewed{\ensuremath{<0.01}}}
\expandafter\def\csname GW251105_125919_CWBPNSBH\endcsname{\reviewed{\ensuremath{<0.01}}}
\expandafter\def\csname GW251108_103243_CWBPNSBH\endcsname{\reviewed{\text{--}}}
\expandafter\def\csname GW251108_173726_CWBPNSBH\endcsname{\reviewed{\ensuremath{<0.01}}}
\expandafter\def\csname GW251108_191328_CWBPNSBH\endcsname{\reviewed{\ensuremath{<0.01}}}
\expandafter\def\csname GW251110_054357_CWBPNSBH\endcsname{\reviewed{\ensuremath{<0.01}}}
\expandafter\def\csname GW251116_232221_CWBPNSBH\endcsname{\reviewed{\ensuremath{<0.01}}}
\expandafter\def\csname GW251117_213833_CWBPNSBH\endcsname{\reviewed{\ensuremath{<0.01}}}

\expandafter\def\csname GW250129_035022_GSTLALPTERRES\endcsname{\reviewed{0.4822456910216784}}
\expandafter\def\csname GW250129_170803_GSTLALPTERRES\endcsname{\reviewed{0.48016710790671435}}
\expandafter\def\csname GW250131_031041_GSTLALPTERRES\endcsname{\reviewed{0.7094378053742021}}
\expandafter\def\csname GW250202_184902_GSTLALPTERRES\endcsname{\reviewed{0.04028569185770656}}
\expandafter\def\csname GW250204_052240_GSTLALPTERRES\endcsname{\reviewed{0.13548610324834287}}
\expandafter\def\csname GW250204_055259_GSTLALPTERRES\endcsname{\reviewed{1.0527492809402522e-10}}
\expandafter\def\csname GW250205_103541_GSTLALPTERRES\endcsname{\reviewed{2.67435777038146e-09}}
\expandafter\def\csname GW250205_215215_GSTLALPTERRES\endcsname{\reviewed{0.005332978738174916}}
\expandafter\def\csname GW250206_212530_GSTLALPTERRES\endcsname{\reviewed{0.9873156745533749}}
\expandafter\def\csname GW250207_115645_GSTLALPTERRES\endcsname{\reviewed{1.6970018500301833e-29}}
\expandafter\def\csname GW250207_160944_GSTLALPTERRES\endcsname{\reviewed{0.4577498232440575}}
\expandafter\def\csname GW250208_035106_GSTLALPTERRES\endcsname{\reviewed{7.522378931074573e-05}}
\expandafter\def\csname GW250208_112702_GSTLALPTERRES\endcsname{\reviewed{0.4861261904475265}}
\expandafter\def\csname GW250209_211438_GSTLALPTERRES\endcsname{\reviewed{0.8266298103802365}}
\expandafter\def\csname GW250210_123213_GSTLALPTERRES\endcsname{\reviewed{0.09431932663739079}}
\expandafter\def\csname GW250211_022546_GSTLALPTERRES\endcsname{\reviewed{8.953217176616303e-11}}
\expandafter\def\csname GW250211_043543_GSTLALPTERRES\endcsname{\reviewed{0.024244828492419875}}
\expandafter\def\csname GW250213_151127_GSTLALPTERRES\endcsname{\reviewed{0.00015445985185366976}}
\expandafter\def\csname GW250226_224838_GSTLALPTERRES\endcsname{\reviewed{8.78595726178131e-07}}
\expandafter\def\csname GW250227_001245_GSTLALPTERRES\endcsname{\reviewed{1.1315296733583886e-05}}
\expandafter\def\csname GW250228_013839_GSTLALPTERRES\endcsname{\reviewed{0.47740857358440303}}
\expandafter\def\csname GW250304_014131_GSTLALPTERRES\endcsname{\reviewed{0.8093084763654301}}
\expandafter\def\csname GW250304_062245_GSTLALPTERRES\endcsname{\reviewed{0.20206720091780436}}
\expandafter\def\csname GW250313_022623_GSTLALPTERRES\endcsname{\reviewed{0.3723449105651136}}
\expandafter\def\csname GW250315_015805_GSTLALPTERRES\endcsname{\reviewed{0.4733347093322192}}
\expandafter\def\csname GW250319_062536_GSTLALPTERRES\endcsname{\reviewed{0.0007582061308924418}}
\expandafter\def\csname GW250319_125814_GSTLALPTERRES\endcsname{\reviewed{0.7322793617065386}}
\expandafter\def\csname GW250321_024326_GSTLALPTERRES\endcsname{\reviewed{0.3092871738967756}}
\expandafter\def\csname GW250326_015406_GSTLALPTERRES\endcsname{\reviewed{4.1583603511282685e-06}}
\expandafter\def\csname GW250327_015331_GSTLALPTERRES\endcsname{\reviewed{0.3142258589573651}}
\expandafter\def\csname GW250328_054027_GSTLALPTERRES\endcsname{\reviewed{5.35178628486864e-38}}
\expandafter\def\csname GW250331_013448_GSTLALPTERRES\endcsname{\reviewed{3.1093922176923e-26}}
\expandafter\def\csname GW250619_203353_GSTLALPTERRES\endcsname{\reviewed{0.38822127679632185}}
\expandafter\def\csname GW250628_182319_GSTLALPTERRES\endcsname{\reviewed{1.3048829211339793e-10}}
\expandafter\def\csname GW250629_055036_GSTLALPTERRES\endcsname{\reviewed{0.000405503021742823}}
\expandafter\def\csname GW250629_121304_GSTLALPTERRES\endcsname{\reviewed{0.014868037611831045}}
\expandafter\def\csname GW250701_203440_GSTLALPTERRES\endcsname{\reviewed{1.418618595794057e-10}}
\expandafter\def\csname GW250701_231746_GSTLALPTERRES\endcsname{\reviewed{3.125725912693149e-10}}
\expandafter\def\csname GW250702_133200_GSTLALPTERRES\endcsname{\reviewed{0.022126265041557815}}
\expandafter\def\csname GW250704_043048_GSTLALPTERRES\endcsname{\reviewed{6.8194717646226694e-18}}
\expandafter\def\csname GW250704_132820_GSTLALPTERRES\endcsname{\reviewed{0.7635408127265699}}
\expandafter\def\csname GW250705_162956_GSTLALPTERRES\endcsname{\reviewed{0.00476136561688418}}
\expandafter\def\csname GW250711_032725_GSTLALPTERRES\endcsname{\reviewed{0.003122926404875925}}
\expandafter\def\csname GW250711_064646_GSTLALPTERRES\endcsname{\reviewed{\text{--}}}
\expandafter\def\csname GW250712_142532_GSTLALPTERRES\endcsname{\reviewed{0.0004852349252337278}}
\expandafter\def\csname GW250717_090104_GSTLALPTERRES\endcsname{\reviewed{0.42403511636072583}}
\expandafter\def\csname GW250725_040944_GSTLALPTERRES\endcsname{\reviewed{0.00013204980639129683}}
\expandafter\def\csname GW250725_042050_GSTLALPTERRES\endcsname{\reviewed{0.00015232672431201265}}
\expandafter\def\csname GW250726_082815_GSTLALPTERRES\endcsname{\reviewed{1.2300478927984693e-08}}
\expandafter\def\csname GW250727_180329_GSTLALPTERRES\endcsname{\reviewed{2.2022872386219894e-26}}
\expandafter\def\csname GW250727_200148_GSTLALPTERRES\endcsname{\reviewed{2.7634697813422262e-11}}
\expandafter\def\csname GW250727_220426_GSTLALPTERRES\endcsname{\reviewed{0.9603945262949475}}
\expandafter\def\csname GW250802_202512_GSTLALPTERRES\endcsname{\reviewed{0.6922306395670952}}
\expandafter\def\csname GW250802_223937_GSTLALPTERRES\endcsname{\reviewed{0.3559837512700582}}
\expandafter\def\csname GW250804_005531_GSTLALPTERRES\endcsname{\reviewed{\text{--}}}
\expandafter\def\csname GW250805_134908_GSTLALPTERRES\endcsname{\reviewed{\text{--}}}
\expandafter\def\csname GW250806_074831_GSTLALPTERRES\endcsname{\reviewed{0.4175386223589616}}
\expandafter\def\csname GW250810_024336_GSTLALPTERRES\endcsname{\reviewed{0.42727522192608286}}
\expandafter\def\csname GW250810_091103_GSTLALPTERRES\endcsname{\reviewed{\text{--}}}
\expandafter\def\csname GW250810_142357_GSTLALPTERRES\endcsname{\reviewed{1.2618788497452979e-12}}
\expandafter\def\csname GW250813_021200_GSTLALPTERRES\endcsname{\reviewed{1.224356441166692e-38}}
\expandafter\def\csname GW250815_155141_GSTLALPTERRES\endcsname{\reviewed{0.6568097960696363}}
\expandafter\def\csname GW250816_090243_GSTLALPTERRES\endcsname{\reviewed{\text{--}}}
\expandafter\def\csname GW250818_020858_GSTLALPTERRES\endcsname{\reviewed{5.571360966373153e-05}}
\expandafter\def\csname GW250827_012757_GSTLALPTERRES\endcsname{\reviewed{2.7261886732767043e-11}}
\expandafter\def\csname GW250827_224940_GSTLALPTERRES\endcsname{\reviewed{9.4796310498348e-07}}
\expandafter\def\csname GW250830_032709_GSTLALPTERRES\endcsname{\reviewed{5.0833957645939605e-06}}
\expandafter\def\csname GW250830_102418_GSTLALPTERRES\endcsname{\reviewed{1.0179225122074882e-34}}
\expandafter\def\csname GW250901_185941_GSTLALPTERRES\endcsname{\reviewed{2.957492346527012e-07}}
\expandafter\def\csname GW250903_191818_GSTLALPTERRES\endcsname{\reviewed{0.9723698717467234}}
\expandafter\def\csname GW250904_033307_GSTLALPTERRES\endcsname{\reviewed{5.366829120984174e-07}}
\expandafter\def\csname GW250904_102208_GSTLALPTERRES\endcsname{\reviewed{1.803328510530363e-18}}
\expandafter\def\csname GW250904_134952_GSTLALPTERRES\endcsname{\reviewed{7.836093768575415e-11}}
\expandafter\def\csname GW250906_122359_GSTLALPTERRES\endcsname{\reviewed{4.6311810101868393e-07}}
\expandafter\def\csname GW250908_143428_GSTLALPTERRES\endcsname{\reviewed{0.003147653882190573}}
\expandafter\def\csname GW250911_074639_GSTLALPTERRES\endcsname{\reviewed{2.8657986421296367e-07}}
\expandafter\def\csname GW250912_064008_GSTLALPTERRES\endcsname{\reviewed{1.4544697035529338e-10}}
\expandafter\def\csname GW250912_200417_GSTLALPTERRES\endcsname{\reviewed{0.3047682382175883}}
\expandafter\def\csname GW250917_132154_GSTLALPTERRES\endcsname{\reviewed{8.867209512949633e-07}}
\expandafter\def\csname GW250926_021111_GSTLALPTERRES\endcsname{\reviewed{0.22014188241449528}}
\expandafter\def\csname GW250927_152448_GSTLALPTERRES\endcsname{\reviewed{0.09454476345422563}}
\expandafter\def\csname GW250927_173041_GSTLALPTERRES\endcsname{\reviewed{0.024705730212978835}}
\expandafter\def\csname GW250929_002732_GSTLALPTERRES\endcsname{\reviewed{0.04829357326511311}}
\expandafter\def\csname GW250929_024108_GSTLALPTERRES\endcsname{\reviewed{0.3913899910327957}}
\expandafter\def\csname GW251006_233717_GSTLALPTERRES\endcsname{\reviewed{\text{--}}}
\expandafter\def\csname GW251007_073016_GSTLALPTERRES\endcsname{\reviewed{\text{--}}}
\expandafter\def\csname GW251013_024414_GSTLALPTERRES\endcsname{\reviewed{0.0004771798067963077}}
\expandafter\def\csname GW251014_113323_GSTLALPTERRES\endcsname{\reviewed{8.131213220726434e-36}}
\expandafter\def\csname GW251016_125505_GSTLALPTERRES\endcsname{\reviewed{0.28968600553397783}}
\expandafter\def\csname GW251018_152547_GSTLALPTERRES\endcsname{\reviewed{1.1087968501711904e-09}}
\expandafter\def\csname GW251021_032215_GSTLALPTERRES\endcsname{\reviewed{3.5038858757958765e-06}}
\expandafter\def\csname GW251026_211605_GSTLALPTERRES\endcsname{\reviewed{1.1703056402636896e-07}}
\expandafter\def\csname GW251031_185915_GSTLALPTERRES\endcsname{\reviewed{5.48648195561033e-05}}
\expandafter\def\csname GW251103_220526_GSTLALPTERRES\endcsname{\reviewed{4.109187021361619e-07}}
\expandafter\def\csname GW251105_125919_GSTLALPTERRES\endcsname{\reviewed{6.660434875302411e-16}}
\expandafter\def\csname GW251108_103243_GSTLALPTERRES\endcsname{\reviewed{2.7680626119978405e-10}}
\expandafter\def\csname GW251108_173726_GSTLALPTERRES\endcsname{\reviewed{0.9105163500795492}}
\expandafter\def\csname GW251108_191328_GSTLALPTERRES\endcsname{\reviewed{5.329814390256075e-06}}
\expandafter\def\csname GW251110_054357_GSTLALPTERRES\endcsname{\reviewed{0.17411143866593565}}
\expandafter\def\csname GW251116_232221_GSTLALPTERRES\endcsname{\reviewed{1.2202192071008378e-35}}
\expandafter\def\csname GW251117_213833_GSTLALPTERRES\endcsname{\reviewed{6.87506474617038e-15}}

\expandafter\def\csname GW250129_035022_GSTLALPASTRO\endcsname{\reviewed{0.52}}
\expandafter\def\csname GW250129_170803_GSTLALPASTRO\endcsname{\reviewed{0.52}}
\expandafter\def\csname GW250131_031041_GSTLALPASTRO\endcsname{\reviewed{0.29}}
\expandafter\def\csname GW250202_184902_GSTLALPASTRO\endcsname{\reviewed{0.96}}
\expandafter\def\csname GW250204_052240_GSTLALPASTRO\endcsname{\reviewed{0.86}}
\expandafter\def\csname GW250204_055259_GSTLALPASTRO\endcsname{\reviewed{\ensuremath{>0.99}}}
\expandafter\def\csname GW250205_103541_GSTLALPASTRO\endcsname{\reviewed{\ensuremath{>0.99}}}
\expandafter\def\csname GW250205_215215_GSTLALPASTRO\endcsname{\reviewed{\ensuremath{>0.99}}}
\expandafter\def\csname GW250206_212530_GSTLALPASTRO\endcsname{\reviewed{0.01}}
\expandafter\def\csname GW250207_115645_GSTLALPASTRO\endcsname{\reviewed{\ensuremath{>0.99}}}
\expandafter\def\csname GW250207_160944_GSTLALPASTRO\endcsname{\reviewed{0.54}}
\expandafter\def\csname GW250208_035106_GSTLALPASTRO\endcsname{\reviewed{\ensuremath{>0.99}}}
\expandafter\def\csname GW250208_112702_GSTLALPASTRO\endcsname{\reviewed{0.51}}
\expandafter\def\csname GW250209_211438_GSTLALPASTRO\endcsname{\reviewed{0.17}}
\expandafter\def\csname GW250210_123213_GSTLALPASTRO\endcsname{\reviewed{0.91}}
\expandafter\def\csname GW250211_022546_GSTLALPASTRO\endcsname{\reviewed{\ensuremath{>0.99}}}
\expandafter\def\csname GW250211_043543_GSTLALPASTRO\endcsname{\reviewed{0.98}}
\expandafter\def\csname GW250213_151127_GSTLALPASTRO\endcsname{\reviewed{\ensuremath{>0.99}}}
\expandafter\def\csname GW250226_224838_GSTLALPASTRO\endcsname{\reviewed{\ensuremath{>0.99}}}
\expandafter\def\csname GW250227_001245_GSTLALPASTRO\endcsname{\reviewed{\ensuremath{>0.99}}}
\expandafter\def\csname GW250228_013839_GSTLALPASTRO\endcsname{\reviewed{0.52}}
\expandafter\def\csname GW250304_014131_GSTLALPASTRO\endcsname{\reviewed{0.19}}
\expandafter\def\csname GW250304_062245_GSTLALPASTRO\endcsname{\reviewed{0.80}}
\expandafter\def\csname GW250313_022623_GSTLALPASTRO\endcsname{\reviewed{0.63}}
\expandafter\def\csname GW250315_015805_GSTLALPASTRO\endcsname{\reviewed{0.53}}
\expandafter\def\csname GW250319_062536_GSTLALPASTRO\endcsname{\reviewed{\ensuremath{>0.99}}}
\expandafter\def\csname GW250319_125814_GSTLALPASTRO\endcsname{\reviewed{0.27}}
\expandafter\def\csname GW250321_024326_GSTLALPASTRO\endcsname{\reviewed{0.69}}
\expandafter\def\csname GW250326_015406_GSTLALPASTRO\endcsname{\reviewed{\ensuremath{>0.99}}}
\expandafter\def\csname GW250327_015331_GSTLALPASTRO\endcsname{\reviewed{0.69}}
\expandafter\def\csname GW250328_054027_GSTLALPASTRO\endcsname{\reviewed{\ensuremath{>0.99}}}
\expandafter\def\csname GW250331_013448_GSTLALPASTRO\endcsname{\reviewed{\ensuremath{>0.99}}}
\expandafter\def\csname GW250619_203353_GSTLALPASTRO\endcsname{\reviewed{0.61}}
\expandafter\def\csname GW250628_182319_GSTLALPASTRO\endcsname{\reviewed{\ensuremath{>0.99}}}
\expandafter\def\csname GW250629_055036_GSTLALPASTRO\endcsname{\reviewed{\ensuremath{>0.99}}}
\expandafter\def\csname GW250629_121304_GSTLALPASTRO\endcsname{\reviewed{0.99}}
\expandafter\def\csname GW250701_203440_GSTLALPASTRO\endcsname{\reviewed{\ensuremath{>0.99}}}
\expandafter\def\csname GW250701_231746_GSTLALPASTRO\endcsname{\reviewed{\ensuremath{>0.99}}}
\expandafter\def\csname GW250702_133200_GSTLALPASTRO\endcsname{\reviewed{0.98}}
\expandafter\def\csname GW250704_043048_GSTLALPASTRO\endcsname{\reviewed{\ensuremath{>0.99}}}
\expandafter\def\csname GW250704_132820_GSTLALPASTRO\endcsname{\reviewed{0.24}}
\expandafter\def\csname GW250705_162956_GSTLALPASTRO\endcsname{\reviewed{\ensuremath{>0.99}}}
\expandafter\def\csname GW250711_032725_GSTLALPASTRO\endcsname{\reviewed{\ensuremath{>0.99}}}
\expandafter\def\csname GW250711_064646_GSTLALPASTRO\endcsname{\reviewed{\text{--}}}
\expandafter\def\csname GW250712_142532_GSTLALPASTRO\endcsname{\reviewed{\ensuremath{>0.99}}}
\expandafter\def\csname GW250717_090104_GSTLALPASTRO\endcsname{\reviewed{0.58}}
\expandafter\def\csname GW250725_040944_GSTLALPASTRO\endcsname{\reviewed{\ensuremath{>0.99}}}
\expandafter\def\csname GW250725_042050_GSTLALPASTRO\endcsname{\reviewed{\ensuremath{>0.99}}}
\expandafter\def\csname GW250726_082815_GSTLALPASTRO\endcsname{\reviewed{\ensuremath{>0.99}}}
\expandafter\def\csname GW250727_180329_GSTLALPASTRO\endcsname{\reviewed{\ensuremath{>0.99}}}
\expandafter\def\csname GW250727_200148_GSTLALPASTRO\endcsname{\reviewed{\ensuremath{>0.99}}}
\expandafter\def\csname GW250727_220426_GSTLALPASTRO\endcsname{\reviewed{0.04}}
\expandafter\def\csname GW250802_202512_GSTLALPASTRO\endcsname{\reviewed{0.31}}
\expandafter\def\csname GW250802_223937_GSTLALPASTRO\endcsname{\reviewed{0.64}}
\expandafter\def\csname GW250804_005531_GSTLALPASTRO\endcsname{\reviewed{\text{--}}}
\expandafter\def\csname GW250805_134908_GSTLALPASTRO\endcsname{\reviewed{\text{--}}}
\expandafter\def\csname GW250806_074831_GSTLALPASTRO\endcsname{\reviewed{0.58}}
\expandafter\def\csname GW250810_024336_GSTLALPASTRO\endcsname{\reviewed{0.57}}
\expandafter\def\csname GW250810_091103_GSTLALPASTRO\endcsname{\reviewed{\text{--}}}
\expandafter\def\csname GW250810_142357_GSTLALPASTRO\endcsname{\reviewed{\ensuremath{>0.99}}}
\expandafter\def\csname GW250813_021200_GSTLALPASTRO\endcsname{\reviewed{\ensuremath{>0.99}}}
\expandafter\def\csname GW250815_155141_GSTLALPASTRO\endcsname{\reviewed{0.34}}
\expandafter\def\csname GW250816_090243_GSTLALPASTRO\endcsname{\reviewed{\text{--}}}
\expandafter\def\csname GW250818_020858_GSTLALPASTRO\endcsname{\reviewed{\ensuremath{>0.99}}}
\expandafter\def\csname GW250827_012757_GSTLALPASTRO\endcsname{\reviewed{\ensuremath{>0.99}}}
\expandafter\def\csname GW250827_224940_GSTLALPASTRO\endcsname{\reviewed{\ensuremath{>0.99}}}
\expandafter\def\csname GW250830_032709_GSTLALPASTRO\endcsname{\reviewed{\ensuremath{>0.99}}}
\expandafter\def\csname GW250830_102418_GSTLALPASTRO\endcsname{\reviewed{\ensuremath{>0.99}}}
\expandafter\def\csname GW250901_185941_GSTLALPASTRO\endcsname{\reviewed{\ensuremath{>0.99}}}
\expandafter\def\csname GW250903_191818_GSTLALPASTRO\endcsname{\reviewed{0.03}}
\expandafter\def\csname GW250904_033307_GSTLALPASTRO\endcsname{\reviewed{\ensuremath{>0.99}}}
\expandafter\def\csname GW250904_102208_GSTLALPASTRO\endcsname{\reviewed{\ensuremath{>0.99}}}
\expandafter\def\csname GW250904_134952_GSTLALPASTRO\endcsname{\reviewed{\ensuremath{>0.99}}}
\expandafter\def\csname GW250906_122359_GSTLALPASTRO\endcsname{\reviewed{\ensuremath{>0.99}}}
\expandafter\def\csname GW250908_143428_GSTLALPASTRO\endcsname{\reviewed{\ensuremath{>0.99}}}
\expandafter\def\csname GW250911_074639_GSTLALPASTRO\endcsname{\reviewed{\ensuremath{>0.99}}}
\expandafter\def\csname GW250912_064008_GSTLALPASTRO\endcsname{\reviewed{\ensuremath{>0.99}}}
\expandafter\def\csname GW250912_200417_GSTLALPASTRO\endcsname{\reviewed{0.70}}
\expandafter\def\csname GW250917_132154_GSTLALPASTRO\endcsname{\reviewed{\ensuremath{>0.99}}}
\expandafter\def\csname GW250926_021111_GSTLALPASTRO\endcsname{\reviewed{0.78}}
\expandafter\def\csname GW250927_152448_GSTLALPASTRO\endcsname{\reviewed{0.91}}
\expandafter\def\csname GW250927_173041_GSTLALPASTRO\endcsname{\reviewed{0.98}}
\expandafter\def\csname GW250929_002732_GSTLALPASTRO\endcsname{\reviewed{0.95}}
\expandafter\def\csname GW250929_024108_GSTLALPASTRO\endcsname{\reviewed{0.61}}
\expandafter\def\csname GW251006_233717_GSTLALPASTRO\endcsname{\reviewed{\text{--}}}
\expandafter\def\csname GW251007_073016_GSTLALPASTRO\endcsname{\reviewed{\text{--}}}
\expandafter\def\csname GW251013_024414_GSTLALPASTRO\endcsname{\reviewed{\ensuremath{>0.99}}}
\expandafter\def\csname GW251014_113323_GSTLALPASTRO\endcsname{\reviewed{\ensuremath{>0.99}}}
\expandafter\def\csname GW251016_125505_GSTLALPASTRO\endcsname{\reviewed{0.71}}
\expandafter\def\csname GW251018_152547_GSTLALPASTRO\endcsname{\reviewed{\ensuremath{>0.99}}}
\expandafter\def\csname GW251021_032215_GSTLALPASTRO\endcsname{\reviewed{\ensuremath{>0.99}}}
\expandafter\def\csname GW251026_211605_GSTLALPASTRO\endcsname{\reviewed{\ensuremath{>0.99}}}
\expandafter\def\csname GW251031_185915_GSTLALPASTRO\endcsname{\reviewed{\ensuremath{>0.99}}}
\expandafter\def\csname GW251103_220526_GSTLALPASTRO\endcsname{\reviewed{\ensuremath{>0.99}}}
\expandafter\def\csname GW251105_125919_GSTLALPASTRO\endcsname{\reviewed{\ensuremath{>0.99}}}
\expandafter\def\csname GW251108_103243_GSTLALPASTRO\endcsname{\reviewed{\ensuremath{>0.99}}}
\expandafter\def\csname GW251108_173726_GSTLALPASTRO\endcsname{\reviewed{0.09}}
\expandafter\def\csname GW251108_191328_GSTLALPASTRO\endcsname{\reviewed{\ensuremath{>0.99}}}
\expandafter\def\csname GW251110_054357_GSTLALPASTRO\endcsname{\reviewed{0.83}}
\expandafter\def\csname GW251116_232221_GSTLALPASTRO\endcsname{\reviewed{\ensuremath{>0.99}}}
\expandafter\def\csname GW251117_213833_GSTLALPASTRO\endcsname{\reviewed{\ensuremath{>0.99}}}
\newcommand{\GSTLALPASTRO}[1]{\csname #1_GSTLALPASTRO\endcsname}

\expandafter\def\csname GW250129_035022_GSTLALMEETSPASTROTHRESH\endcsname{\reviewed{}}
\expandafter\def\csname GW250129_170803_GSTLALMEETSPASTROTHRESH\endcsname{\reviewed{}}
\expandafter\def\csname GW250131_031041_GSTLALMEETSPASTROTHRESH\endcsname{\reviewed{\it }}
\expandafter\def\csname GW250202_184902_GSTLALMEETSPASTROTHRESH\endcsname{\reviewed{}}
\expandafter\def\csname GW250204_052240_GSTLALMEETSPASTROTHRESH\endcsname{\reviewed{}}
\expandafter\def\csname GW250204_055259_GSTLALMEETSPASTROTHRESH\endcsname{\reviewed{}}
\expandafter\def\csname GW250205_103541_GSTLALMEETSPASTROTHRESH\endcsname{\reviewed{}}
\expandafter\def\csname GW250205_215215_GSTLALMEETSPASTROTHRESH\endcsname{\reviewed{}}
\expandafter\def\csname GW250206_212530_GSTLALMEETSPASTROTHRESH\endcsname{\reviewed{\it }}
\expandafter\def\csname GW250207_115645_GSTLALMEETSPASTROTHRESH\endcsname{\reviewed{}}
\expandafter\def\csname GW250207_160944_GSTLALMEETSPASTROTHRESH\endcsname{\reviewed{}}
\expandafter\def\csname GW250208_035106_GSTLALMEETSPASTROTHRESH\endcsname{\reviewed{}}
\expandafter\def\csname GW250208_112702_GSTLALMEETSPASTROTHRESH\endcsname{\reviewed{}}
\expandafter\def\csname GW250209_211438_GSTLALMEETSPASTROTHRESH\endcsname{\reviewed{\it }}
\expandafter\def\csname GW250210_123213_GSTLALMEETSPASTROTHRESH\endcsname{\reviewed{}}
\expandafter\def\csname GW250211_022546_GSTLALMEETSPASTROTHRESH\endcsname{\reviewed{}}
\expandafter\def\csname GW250211_043543_GSTLALMEETSPASTROTHRESH\endcsname{\reviewed{}}
\expandafter\def\csname GW250213_151127_GSTLALMEETSPASTROTHRESH\endcsname{\reviewed{}}
\expandafter\def\csname GW250226_224838_GSTLALMEETSPASTROTHRESH\endcsname{\reviewed{}}
\expandafter\def\csname GW250227_001245_GSTLALMEETSPASTROTHRESH\endcsname{\reviewed{}}
\expandafter\def\csname GW250228_013839_GSTLALMEETSPASTROTHRESH\endcsname{\reviewed{}}
\expandafter\def\csname GW250304_014131_GSTLALMEETSPASTROTHRESH\endcsname{\reviewed{\it }}
\expandafter\def\csname GW250304_062245_GSTLALMEETSPASTROTHRESH\endcsname{\reviewed{}}
\expandafter\def\csname GW250313_022623_GSTLALMEETSPASTROTHRESH\endcsname{\reviewed{}}
\expandafter\def\csname GW250315_015805_GSTLALMEETSPASTROTHRESH\endcsname{\reviewed{}}
\expandafter\def\csname GW250319_062536_GSTLALMEETSPASTROTHRESH\endcsname{\reviewed{}}
\expandafter\def\csname GW250319_125814_GSTLALMEETSPASTROTHRESH\endcsname{\reviewed{\it }}
\expandafter\def\csname GW250321_024326_GSTLALMEETSPASTROTHRESH\endcsname{\reviewed{}}
\expandafter\def\csname GW250326_015406_GSTLALMEETSPASTROTHRESH\endcsname{\reviewed{}}
\expandafter\def\csname GW250327_015331_GSTLALMEETSPASTROTHRESH\endcsname{\reviewed{}}
\expandafter\def\csname GW250328_054027_GSTLALMEETSPASTROTHRESH\endcsname{\reviewed{}}
\expandafter\def\csname GW250331_013448_GSTLALMEETSPASTROTHRESH\endcsname{\reviewed{}}
\expandafter\def\csname GW250619_203353_GSTLALMEETSPASTROTHRESH\endcsname{\reviewed{}}
\expandafter\def\csname GW250628_182319_GSTLALMEETSPASTROTHRESH\endcsname{\reviewed{}}
\expandafter\def\csname GW250629_055036_GSTLALMEETSPASTROTHRESH\endcsname{\reviewed{}}
\expandafter\def\csname GW250629_121304_GSTLALMEETSPASTROTHRESH\endcsname{\reviewed{}}
\expandafter\def\csname GW250701_203440_GSTLALMEETSPASTROTHRESH\endcsname{\reviewed{}}
\expandafter\def\csname GW250701_231746_GSTLALMEETSPASTROTHRESH\endcsname{\reviewed{}}
\expandafter\def\csname GW250702_133200_GSTLALMEETSPASTROTHRESH\endcsname{\reviewed{}}
\expandafter\def\csname GW250704_043048_GSTLALMEETSPASTROTHRESH\endcsname{\reviewed{}}
\expandafter\def\csname GW250704_132820_GSTLALMEETSPASTROTHRESH\endcsname{\reviewed{\it }}
\expandafter\def\csname GW250705_162956_GSTLALMEETSPASTROTHRESH\endcsname{\reviewed{}}
\expandafter\def\csname GW250711_032725_GSTLALMEETSPASTROTHRESH\endcsname{\reviewed{}}
\expandafter\def\csname GW250711_064646_GSTLALMEETSPASTROTHRESH\endcsname{\reviewed{}}
\expandafter\def\csname GW250712_142532_GSTLALMEETSPASTROTHRESH\endcsname{\reviewed{}}
\expandafter\def\csname GW250717_090104_GSTLALMEETSPASTROTHRESH\endcsname{\reviewed{}}
\expandafter\def\csname GW250725_040944_GSTLALMEETSPASTROTHRESH\endcsname{\reviewed{}}
\expandafter\def\csname GW250725_042050_GSTLALMEETSPASTROTHRESH\endcsname{\reviewed{}}
\expandafter\def\csname GW250726_082815_GSTLALMEETSPASTROTHRESH\endcsname{\reviewed{}}
\expandafter\def\csname GW250727_180329_GSTLALMEETSPASTROTHRESH\endcsname{\reviewed{}}
\expandafter\def\csname GW250727_200148_GSTLALMEETSPASTROTHRESH\endcsname{\reviewed{}}
\expandafter\def\csname GW250727_220426_GSTLALMEETSPASTROTHRESH\endcsname{\reviewed{\it }}
\expandafter\def\csname GW250802_202512_GSTLALMEETSPASTROTHRESH\endcsname{\reviewed{\it }}
\expandafter\def\csname GW250802_223937_GSTLALMEETSPASTROTHRESH\endcsname{\reviewed{}}
\expandafter\def\csname GW250804_005531_GSTLALMEETSPASTROTHRESH\endcsname{\reviewed{}}
\expandafter\def\csname GW250805_134908_GSTLALMEETSPASTROTHRESH\endcsname{\reviewed{}}
\expandafter\def\csname GW250806_074831_GSTLALMEETSPASTROTHRESH\endcsname{\reviewed{}}
\expandafter\def\csname GW250810_024336_GSTLALMEETSPASTROTHRESH\endcsname{\reviewed{}}
\expandafter\def\csname GW250810_091103_GSTLALMEETSPASTROTHRESH\endcsname{\reviewed{}}
\expandafter\def\csname GW250810_142357_GSTLALMEETSPASTROTHRESH\endcsname{\reviewed{}}
\expandafter\def\csname GW250813_021200_GSTLALMEETSPASTROTHRESH\endcsname{\reviewed{}}
\expandafter\def\csname GW250815_155141_GSTLALMEETSPASTROTHRESH\endcsname{\reviewed{\it }}
\expandafter\def\csname GW250816_090243_GSTLALMEETSPASTROTHRESH\endcsname{\reviewed{}}
\expandafter\def\csname GW250818_020858_GSTLALMEETSPASTROTHRESH\endcsname{\reviewed{}}
\expandafter\def\csname GW250827_012757_GSTLALMEETSPASTROTHRESH\endcsname{\reviewed{}}
\expandafter\def\csname GW250827_224940_GSTLALMEETSPASTROTHRESH\endcsname{\reviewed{}}
\expandafter\def\csname GW250830_032709_GSTLALMEETSPASTROTHRESH\endcsname{\reviewed{}}
\expandafter\def\csname GW250830_102418_GSTLALMEETSPASTROTHRESH\endcsname{\reviewed{}}
\expandafter\def\csname GW250901_185941_GSTLALMEETSPASTROTHRESH\endcsname{\reviewed{}}
\expandafter\def\csname GW250903_191818_GSTLALMEETSPASTROTHRESH\endcsname{\reviewed{\it }}
\expandafter\def\csname GW250904_033307_GSTLALMEETSPASTROTHRESH\endcsname{\reviewed{}}
\expandafter\def\csname GW250904_102208_GSTLALMEETSPASTROTHRESH\endcsname{\reviewed{}}
\expandafter\def\csname GW250904_134952_GSTLALMEETSPASTROTHRESH\endcsname{\reviewed{}}
\expandafter\def\csname GW250906_122359_GSTLALMEETSPASTROTHRESH\endcsname{\reviewed{}}
\expandafter\def\csname GW250908_143428_GSTLALMEETSPASTROTHRESH\endcsname{\reviewed{}}
\expandafter\def\csname GW250911_074639_GSTLALMEETSPASTROTHRESH\endcsname{\reviewed{}}
\expandafter\def\csname GW250912_064008_GSTLALMEETSPASTROTHRESH\endcsname{\reviewed{}}
\expandafter\def\csname GW250912_200417_GSTLALMEETSPASTROTHRESH\endcsname{\reviewed{}}
\expandafter\def\csname GW250917_132154_GSTLALMEETSPASTROTHRESH\endcsname{\reviewed{}}
\expandafter\def\csname GW250926_021111_GSTLALMEETSPASTROTHRESH\endcsname{\reviewed{}}
\expandafter\def\csname GW250927_152448_GSTLALMEETSPASTROTHRESH\endcsname{\reviewed{}}
\expandafter\def\csname GW250927_173041_GSTLALMEETSPASTROTHRESH\endcsname{\reviewed{}}
\expandafter\def\csname GW250929_002732_GSTLALMEETSPASTROTHRESH\endcsname{\reviewed{}}
\expandafter\def\csname GW250929_024108_GSTLALMEETSPASTROTHRESH\endcsname{\reviewed{}}
\expandafter\def\csname GW251006_233717_GSTLALMEETSPASTROTHRESH\endcsname{\reviewed{}}
\expandafter\def\csname GW251007_073016_GSTLALMEETSPASTROTHRESH\endcsname{\reviewed{}}
\expandafter\def\csname GW251013_024414_GSTLALMEETSPASTROTHRESH\endcsname{\reviewed{}}
\expandafter\def\csname GW251014_113323_GSTLALMEETSPASTROTHRESH\endcsname{\reviewed{}}
\expandafter\def\csname GW251016_125505_GSTLALMEETSPASTROTHRESH\endcsname{\reviewed{}}
\expandafter\def\csname GW251018_152547_GSTLALMEETSPASTROTHRESH\endcsname{\reviewed{}}
\expandafter\def\csname GW251021_032215_GSTLALMEETSPASTROTHRESH\endcsname{\reviewed{}}
\expandafter\def\csname GW251026_211605_GSTLALMEETSPASTROTHRESH\endcsname{\reviewed{}}
\expandafter\def\csname GW251031_185915_GSTLALMEETSPASTROTHRESH\endcsname{\reviewed{}}
\expandafter\def\csname GW251103_220526_GSTLALMEETSPASTROTHRESH\endcsname{\reviewed{}}
\expandafter\def\csname GW251105_125919_GSTLALMEETSPASTROTHRESH\endcsname{\reviewed{}}
\expandafter\def\csname GW251108_103243_GSTLALMEETSPASTROTHRESH\endcsname{\reviewed{}}
\expandafter\def\csname GW251108_173726_GSTLALMEETSPASTROTHRESH\endcsname{\reviewed{\it }}
\expandafter\def\csname GW251108_191328_GSTLALMEETSPASTROTHRESH\endcsname{\reviewed{}}
\expandafter\def\csname GW251110_054357_GSTLALMEETSPASTROTHRESH\endcsname{\reviewed{}}
\expandafter\def\csname GW251116_232221_GSTLALMEETSPASTROTHRESH\endcsname{\reviewed{}}
\expandafter\def\csname GW251117_213833_GSTLALMEETSPASTROTHRESH\endcsname{\reviewed{}}

\expandafter\def\csname GW250129_035022_GSTLALPBBH\endcsname{\reviewed{0.52}}
\expandafter\def\csname GW250129_170803_GSTLALPBBH\endcsname{\reviewed{0.52}}
\expandafter\def\csname GW250131_031041_GSTLALPBBH\endcsname{\reviewed{0.29}}
\expandafter\def\csname GW250202_184902_GSTLALPBBH\endcsname{\reviewed{0.96}}
\expandafter\def\csname GW250204_052240_GSTLALPBBH\endcsname{\reviewed{0.86}}
\expandafter\def\csname GW250204_055259_GSTLALPBBH\endcsname{\reviewed{\ensuremath{>0.99}}}
\expandafter\def\csname GW250205_103541_GSTLALPBBH\endcsname{\reviewed{\ensuremath{>0.99}}}
\expandafter\def\csname GW250205_215215_GSTLALPBBH\endcsname{\reviewed{\ensuremath{>0.99}}}
\expandafter\def\csname GW250206_212530_GSTLALPBBH\endcsname{\reviewed{\ensuremath{<0.01}}}
\expandafter\def\csname GW250207_115645_GSTLALPBBH\endcsname{\reviewed{\ensuremath{>0.99}}}
\expandafter\def\csname GW250207_160944_GSTLALPBBH\endcsname{\reviewed{0.54}}
\expandafter\def\csname GW250208_035106_GSTLALPBBH\endcsname{\reviewed{\ensuremath{>0.99}}}
\expandafter\def\csname GW250208_112702_GSTLALPBBH\endcsname{\reviewed{0.51}}
\expandafter\def\csname GW250209_211438_GSTLALPBBH\endcsname{\reviewed{0.17}}
\expandafter\def\csname GW250210_123213_GSTLALPBBH\endcsname{\reviewed{0.91}}
\expandafter\def\csname GW250211_022546_GSTLALPBBH\endcsname{\reviewed{\ensuremath{>0.99}}}
\expandafter\def\csname GW250211_043543_GSTLALPBBH\endcsname{\reviewed{0.98}}
\expandafter\def\csname GW250213_151127_GSTLALPBBH\endcsname{\reviewed{\ensuremath{>0.99}}}
\expandafter\def\csname GW250226_224838_GSTLALPBBH\endcsname{\reviewed{\ensuremath{>0.99}}}
\expandafter\def\csname GW250227_001245_GSTLALPBBH\endcsname{\reviewed{\ensuremath{>0.99}}}
\expandafter\def\csname GW250228_013839_GSTLALPBBH\endcsname{\reviewed{0.52}}
\expandafter\def\csname GW250304_014131_GSTLALPBBH\endcsname{\reviewed{0.19}}
\expandafter\def\csname GW250304_062245_GSTLALPBBH\endcsname{\reviewed{0.80}}
\expandafter\def\csname GW250313_022623_GSTLALPBBH\endcsname{\reviewed{0.63}}
\expandafter\def\csname GW250315_015805_GSTLALPBBH\endcsname{\reviewed{0.53}}
\expandafter\def\csname GW250319_062536_GSTLALPBBH\endcsname{\reviewed{\ensuremath{>0.99}}}
\expandafter\def\csname GW250319_125814_GSTLALPBBH\endcsname{\reviewed{0.27}}
\expandafter\def\csname GW250321_024326_GSTLALPBBH\endcsname{\reviewed{0.69}}
\expandafter\def\csname GW250326_015406_GSTLALPBBH\endcsname{\reviewed{\ensuremath{>0.99}}}
\expandafter\def\csname GW250327_015331_GSTLALPBBH\endcsname{\reviewed{0.69}}
\expandafter\def\csname GW250328_054027_GSTLALPBBH\endcsname{\reviewed{\ensuremath{>0.99}}}
\expandafter\def\csname GW250331_013448_GSTLALPBBH\endcsname{\reviewed{\ensuremath{>0.99}}}
\expandafter\def\csname GW250619_203353_GSTLALPBBH\endcsname{\reviewed{0.61}}
\expandafter\def\csname GW250628_182319_GSTLALPBBH\endcsname{\reviewed{\ensuremath{>0.99}}}
\expandafter\def\csname GW250629_055036_GSTLALPBBH\endcsname{\reviewed{\ensuremath{>0.99}}}
\expandafter\def\csname GW250629_121304_GSTLALPBBH\endcsname{\reviewed{0.99}}
\expandafter\def\csname GW250701_203440_GSTLALPBBH\endcsname{\reviewed{\ensuremath{>0.99}}}
\expandafter\def\csname GW250701_231746_GSTLALPBBH\endcsname{\reviewed{\ensuremath{>0.99}}}
\expandafter\def\csname GW250702_133200_GSTLALPBBH\endcsname{\reviewed{0.98}}
\expandafter\def\csname GW250704_043048_GSTLALPBBH\endcsname{\reviewed{\ensuremath{>0.99}}}
\expandafter\def\csname GW250704_132820_GSTLALPBBH\endcsname{\reviewed{0.24}}
\expandafter\def\csname GW250705_162956_GSTLALPBBH\endcsname{\reviewed{\ensuremath{>0.99}}}
\expandafter\def\csname GW250711_032725_GSTLALPBBH\endcsname{\reviewed{\ensuremath{>0.99}}}
\expandafter\def\csname GW250711_064646_GSTLALPBBH\endcsname{\reviewed{\text{--}}}
\expandafter\def\csname GW250712_142532_GSTLALPBBH\endcsname{\reviewed{\ensuremath{>0.99}}}
\expandafter\def\csname GW250717_090104_GSTLALPBBH\endcsname{\reviewed{0.58}}
\expandafter\def\csname GW250725_040944_GSTLALPBBH\endcsname{\reviewed{\ensuremath{>0.99}}}
\expandafter\def\csname GW250725_042050_GSTLALPBBH\endcsname{\reviewed{\ensuremath{>0.99}}}
\expandafter\def\csname GW250726_082815_GSTLALPBBH\endcsname{\reviewed{\ensuremath{>0.99}}}
\expandafter\def\csname GW250727_180329_GSTLALPBBH\endcsname{\reviewed{\ensuremath{>0.99}}}
\expandafter\def\csname GW250727_200148_GSTLALPBBH\endcsname{\reviewed{\ensuremath{>0.99}}}
\expandafter\def\csname GW250727_220426_GSTLALPBBH\endcsname{\reviewed{0.04}}
\expandafter\def\csname GW250802_202512_GSTLALPBBH\endcsname{\reviewed{0.31}}
\expandafter\def\csname GW250802_223937_GSTLALPBBH\endcsname{\reviewed{0.64}}
\expandafter\def\csname GW250804_005531_GSTLALPBBH\endcsname{\reviewed{\text{--}}}
\expandafter\def\csname GW250805_134908_GSTLALPBBH\endcsname{\reviewed{\text{--}}}
\expandafter\def\csname GW250806_074831_GSTLALPBBH\endcsname{\reviewed{0.58}}
\expandafter\def\csname GW250810_024336_GSTLALPBBH\endcsname{\reviewed{0.57}}
\expandafter\def\csname GW250810_091103_GSTLALPBBH\endcsname{\reviewed{\text{--}}}
\expandafter\def\csname GW250810_142357_GSTLALPBBH\endcsname{\reviewed{\ensuremath{>0.99}}}
\expandafter\def\csname GW250813_021200_GSTLALPBBH\endcsname{\reviewed{\ensuremath{>0.99}}}
\expandafter\def\csname GW250815_155141_GSTLALPBBH\endcsname{\reviewed{0.34}}
\expandafter\def\csname GW250816_090243_GSTLALPBBH\endcsname{\reviewed{\text{--}}}
\expandafter\def\csname GW250818_020858_GSTLALPBBH\endcsname{\reviewed{\ensuremath{>0.99}}}
\expandafter\def\csname GW250827_012757_GSTLALPBBH\endcsname{\reviewed{\ensuremath{>0.99}}}
\expandafter\def\csname GW250827_224940_GSTLALPBBH\endcsname{\reviewed{\ensuremath{>0.99}}}
\expandafter\def\csname GW250830_032709_GSTLALPBBH\endcsname{\reviewed{\ensuremath{>0.99}}}
\expandafter\def\csname GW250830_102418_GSTLALPBBH\endcsname{\reviewed{\ensuremath{>0.99}}}
\expandafter\def\csname GW250901_185941_GSTLALPBBH\endcsname{\reviewed{\ensuremath{>0.99}}}
\expandafter\def\csname GW250903_191818_GSTLALPBBH\endcsname{\reviewed{0.03}}
\expandafter\def\csname GW250904_033307_GSTLALPBBH\endcsname{\reviewed{\ensuremath{>0.99}}}
\expandafter\def\csname GW250904_102208_GSTLALPBBH\endcsname{\reviewed{\ensuremath{>0.99}}}
\expandafter\def\csname GW250904_134952_GSTLALPBBH\endcsname{\reviewed{\ensuremath{>0.99}}}
\expandafter\def\csname GW250906_122359_GSTLALPBBH\endcsname{\reviewed{\ensuremath{>0.99}}}
\expandafter\def\csname GW250908_143428_GSTLALPBBH\endcsname{\reviewed{\ensuremath{>0.99}}}
\expandafter\def\csname GW250911_074639_GSTLALPBBH\endcsname{\reviewed{\ensuremath{>0.99}}}
\expandafter\def\csname GW250912_064008_GSTLALPBBH\endcsname{\reviewed{\ensuremath{>0.99}}}
\expandafter\def\csname GW250912_200417_GSTLALPBBH\endcsname{\reviewed{0.70}}
\expandafter\def\csname GW250917_132154_GSTLALPBBH\endcsname{\reviewed{\ensuremath{>0.99}}}
\expandafter\def\csname GW250926_021111_GSTLALPBBH\endcsname{\reviewed{0.78}}
\expandafter\def\csname GW250927_152448_GSTLALPBBH\endcsname{\reviewed{0.91}}
\expandafter\def\csname GW250927_173041_GSTLALPBBH\endcsname{\reviewed{0.98}}
\expandafter\def\csname GW250929_002732_GSTLALPBBH\endcsname{\reviewed{0.95}}
\expandafter\def\csname GW250929_024108_GSTLALPBBH\endcsname{\reviewed{0.61}}
\expandafter\def\csname GW251006_233717_GSTLALPBBH\endcsname{\reviewed{\text{--}}}
\expandafter\def\csname GW251007_073016_GSTLALPBBH\endcsname{\reviewed{\text{--}}}
\expandafter\def\csname GW251013_024414_GSTLALPBBH\endcsname{\reviewed{\ensuremath{>0.99}}}
\expandafter\def\csname GW251014_113323_GSTLALPBBH\endcsname{\reviewed{\ensuremath{>0.99}}}
\expandafter\def\csname GW251016_125505_GSTLALPBBH\endcsname{\reviewed{0.71}}
\expandafter\def\csname GW251018_152547_GSTLALPBBH\endcsname{\reviewed{\ensuremath{>0.99}}}
\expandafter\def\csname GW251021_032215_GSTLALPBBH\endcsname{\reviewed{\ensuremath{>0.99}}}
\expandafter\def\csname GW251026_211605_GSTLALPBBH\endcsname{\reviewed{\ensuremath{>0.99}}}
\expandafter\def\csname GW251031_185915_GSTLALPBBH\endcsname{\reviewed{\ensuremath{>0.99}}}
\expandafter\def\csname GW251103_220526_GSTLALPBBH\endcsname{\reviewed{\ensuremath{>0.99}}}
\expandafter\def\csname GW251105_125919_GSTLALPBBH\endcsname{\reviewed{\ensuremath{>0.99}}}
\expandafter\def\csname GW251108_103243_GSTLALPBBH\endcsname{\reviewed{\ensuremath{>0.99}}}
\expandafter\def\csname GW251108_173726_GSTLALPBBH\endcsname{\reviewed{0.09}}
\expandafter\def\csname GW251108_191328_GSTLALPBBH\endcsname{\reviewed{\ensuremath{>0.99}}}
\expandafter\def\csname GW251110_054357_GSTLALPBBH\endcsname{\reviewed{0.83}}
\expandafter\def\csname GW251116_232221_GSTLALPBBH\endcsname{\reviewed{\ensuremath{>0.99}}}
\expandafter\def\csname GW251117_213833_GSTLALPBBH\endcsname{\reviewed{\ensuremath{>0.99}}}
\newcommand{\GSTLALPBBH}[1]{\csname #1_GSTLALPBBH\endcsname}

\expandafter\def\csname GW250129_035022_GSTLALPBNS\endcsname{\reviewed{\ensuremath{<0.01}}}
\expandafter\def\csname GW250129_170803_GSTLALPBNS\endcsname{\reviewed{\ensuremath{<0.01}}}
\expandafter\def\csname GW250131_031041_GSTLALPBNS\endcsname{\reviewed{\ensuremath{<0.01}}}
\expandafter\def\csname GW250202_184902_GSTLALPBNS\endcsname{\reviewed{\ensuremath{<0.01}}}
\expandafter\def\csname GW250204_052240_GSTLALPBNS\endcsname{\reviewed{\ensuremath{<0.01}}}
\expandafter\def\csname GW250204_055259_GSTLALPBNS\endcsname{\reviewed{\ensuremath{<0.01}}}
\expandafter\def\csname GW250205_103541_GSTLALPBNS\endcsname{\reviewed{\ensuremath{<0.01}}}
\expandafter\def\csname GW250205_215215_GSTLALPBNS\endcsname{\reviewed{\ensuremath{<0.01}}}
\expandafter\def\csname GW250206_212530_GSTLALPBNS\endcsname{\reviewed{\ensuremath{<0.01}}}
\expandafter\def\csname GW250207_115645_GSTLALPBNS\endcsname{\reviewed{\ensuremath{<0.01}}}
\expandafter\def\csname GW250207_160944_GSTLALPBNS\endcsname{\reviewed{\ensuremath{<0.01}}}
\expandafter\def\csname GW250208_035106_GSTLALPBNS\endcsname{\reviewed{\ensuremath{<0.01}}}
\expandafter\def\csname GW250208_112702_GSTLALPBNS\endcsname{\reviewed{\ensuremath{<0.01}}}
\expandafter\def\csname GW250209_211438_GSTLALPBNS\endcsname{\reviewed{\ensuremath{<0.01}}}
\expandafter\def\csname GW250210_123213_GSTLALPBNS\endcsname{\reviewed{\ensuremath{<0.01}}}
\expandafter\def\csname GW250211_022546_GSTLALPBNS\endcsname{\reviewed{\ensuremath{<0.01}}}
\expandafter\def\csname GW250211_043543_GSTLALPBNS\endcsname{\reviewed{\ensuremath{<0.01}}}
\expandafter\def\csname GW250213_151127_GSTLALPBNS\endcsname{\reviewed{\ensuremath{<0.01}}}
\expandafter\def\csname GW250226_224838_GSTLALPBNS\endcsname{\reviewed{\ensuremath{<0.01}}}
\expandafter\def\csname GW250227_001245_GSTLALPBNS\endcsname{\reviewed{\ensuremath{<0.01}}}
\expandafter\def\csname GW250228_013839_GSTLALPBNS\endcsname{\reviewed{\ensuremath{<0.01}}}
\expandafter\def\csname GW250304_014131_GSTLALPBNS\endcsname{\reviewed{\ensuremath{<0.01}}}
\expandafter\def\csname GW250304_062245_GSTLALPBNS\endcsname{\reviewed{\ensuremath{<0.01}}}
\expandafter\def\csname GW250313_022623_GSTLALPBNS\endcsname{\reviewed{\ensuremath{<0.01}}}
\expandafter\def\csname GW250315_015805_GSTLALPBNS\endcsname{\reviewed{\ensuremath{<0.01}}}
\expandafter\def\csname GW250319_062536_GSTLALPBNS\endcsname{\reviewed{\ensuremath{<0.01}}}
\expandafter\def\csname GW250319_125814_GSTLALPBNS\endcsname{\reviewed{\ensuremath{<0.01}}}
\expandafter\def\csname GW250321_024326_GSTLALPBNS\endcsname{\reviewed{\ensuremath{<0.01}}}
\expandafter\def\csname GW250326_015406_GSTLALPBNS\endcsname{\reviewed{\ensuremath{<0.01}}}
\expandafter\def\csname GW250327_015331_GSTLALPBNS\endcsname{\reviewed{\ensuremath{<0.01}}}
\expandafter\def\csname GW250328_054027_GSTLALPBNS\endcsname{\reviewed{\ensuremath{<0.01}}}
\expandafter\def\csname GW250331_013448_GSTLALPBNS\endcsname{\reviewed{\ensuremath{<0.01}}}
\expandafter\def\csname GW250619_203353_GSTLALPBNS\endcsname{\reviewed{\ensuremath{<0.01}}}
\expandafter\def\csname GW250628_182319_GSTLALPBNS\endcsname{\reviewed{\ensuremath{<0.01}}}
\expandafter\def\csname GW250629_055036_GSTLALPBNS\endcsname{\reviewed{\ensuremath{<0.01}}}
\expandafter\def\csname GW250629_121304_GSTLALPBNS\endcsname{\reviewed{\ensuremath{<0.01}}}
\expandafter\def\csname GW250701_203440_GSTLALPBNS\endcsname{\reviewed{\ensuremath{<0.01}}}
\expandafter\def\csname GW250701_231746_GSTLALPBNS\endcsname{\reviewed{\ensuremath{<0.01}}}
\expandafter\def\csname GW250702_133200_GSTLALPBNS\endcsname{\reviewed{\ensuremath{<0.01}}}
\expandafter\def\csname GW250704_043048_GSTLALPBNS\endcsname{\reviewed{\ensuremath{<0.01}}}
\expandafter\def\csname GW250704_132820_GSTLALPBNS\endcsname{\reviewed{\ensuremath{<0.01}}}
\expandafter\def\csname GW250705_162956_GSTLALPBNS\endcsname{\reviewed{\ensuremath{<0.01}}}
\expandafter\def\csname GW250711_032725_GSTLALPBNS\endcsname{\reviewed{\ensuremath{<0.01}}}
\expandafter\def\csname GW250711_064646_GSTLALPBNS\endcsname{\reviewed{\text{--}}}
\expandafter\def\csname GW250712_142532_GSTLALPBNS\endcsname{\reviewed{\ensuremath{<0.01}}}
\expandafter\def\csname GW250717_090104_GSTLALPBNS\endcsname{\reviewed{\ensuremath{<0.01}}}
\expandafter\def\csname GW250725_040944_GSTLALPBNS\endcsname{\reviewed{\ensuremath{<0.01}}}
\expandafter\def\csname GW250725_042050_GSTLALPBNS\endcsname{\reviewed{\ensuremath{<0.01}}}
\expandafter\def\csname GW250726_082815_GSTLALPBNS\endcsname{\reviewed{\ensuremath{<0.01}}}
\expandafter\def\csname GW250727_180329_GSTLALPBNS\endcsname{\reviewed{\ensuremath{<0.01}}}
\expandafter\def\csname GW250727_200148_GSTLALPBNS\endcsname{\reviewed{\ensuremath{<0.01}}}
\expandafter\def\csname GW250727_220426_GSTLALPBNS\endcsname{\reviewed{\ensuremath{<0.01}}}
\expandafter\def\csname GW250802_202512_GSTLALPBNS\endcsname{\reviewed{\ensuremath{<0.01}}}
\expandafter\def\csname GW250802_223937_GSTLALPBNS\endcsname{\reviewed{\ensuremath{<0.01}}}
\expandafter\def\csname GW250804_005531_GSTLALPBNS\endcsname{\reviewed{\text{--}}}
\expandafter\def\csname GW250805_134908_GSTLALPBNS\endcsname{\reviewed{\text{--}}}
\expandafter\def\csname GW250806_074831_GSTLALPBNS\endcsname{\reviewed{\ensuremath{<0.01}}}
\expandafter\def\csname GW250810_024336_GSTLALPBNS\endcsname{\reviewed{\ensuremath{<0.01}}}
\expandafter\def\csname GW250810_091103_GSTLALPBNS\endcsname{\reviewed{\text{--}}}
\expandafter\def\csname GW250810_142357_GSTLALPBNS\endcsname{\reviewed{\ensuremath{<0.01}}}
\expandafter\def\csname GW250813_021200_GSTLALPBNS\endcsname{\reviewed{\ensuremath{<0.01}}}
\expandafter\def\csname GW250815_155141_GSTLALPBNS\endcsname{\reviewed{\ensuremath{<0.01}}}
\expandafter\def\csname GW250816_090243_GSTLALPBNS\endcsname{\reviewed{\text{--}}}
\expandafter\def\csname GW250818_020858_GSTLALPBNS\endcsname{\reviewed{\ensuremath{<0.01}}}
\expandafter\def\csname GW250827_012757_GSTLALPBNS\endcsname{\reviewed{\ensuremath{<0.01}}}
\expandafter\def\csname GW250827_224940_GSTLALPBNS\endcsname{\reviewed{\ensuremath{<0.01}}}
\expandafter\def\csname GW250830_032709_GSTLALPBNS\endcsname{\reviewed{\ensuremath{<0.01}}}
\expandafter\def\csname GW250830_102418_GSTLALPBNS\endcsname{\reviewed{\ensuremath{<0.01}}}
\expandafter\def\csname GW250901_185941_GSTLALPBNS\endcsname{\reviewed{\ensuremath{<0.01}}}
\expandafter\def\csname GW250903_191818_GSTLALPBNS\endcsname{\reviewed{\ensuremath{<0.01}}}
\expandafter\def\csname GW250904_033307_GSTLALPBNS\endcsname{\reviewed{\ensuremath{<0.01}}}
\expandafter\def\csname GW250904_102208_GSTLALPBNS\endcsname{\reviewed{\ensuremath{<0.01}}}
\expandafter\def\csname GW250904_134952_GSTLALPBNS\endcsname{\reviewed{\ensuremath{<0.01}}}
\expandafter\def\csname GW250906_122359_GSTLALPBNS\endcsname{\reviewed{\ensuremath{<0.01}}}
\expandafter\def\csname GW250908_143428_GSTLALPBNS\endcsname{\reviewed{\ensuremath{<0.01}}}
\expandafter\def\csname GW250911_074639_GSTLALPBNS\endcsname{\reviewed{\ensuremath{<0.01}}}
\expandafter\def\csname GW250912_064008_GSTLALPBNS\endcsname{\reviewed{\ensuremath{<0.01}}}
\expandafter\def\csname GW250912_200417_GSTLALPBNS\endcsname{\reviewed{\ensuremath{<0.01}}}
\expandafter\def\csname GW250917_132154_GSTLALPBNS\endcsname{\reviewed{\ensuremath{<0.01}}}
\expandafter\def\csname GW250926_021111_GSTLALPBNS\endcsname{\reviewed{\ensuremath{<0.01}}}
\expandafter\def\csname GW250927_152448_GSTLALPBNS\endcsname{\reviewed{\ensuremath{<0.01}}}
\expandafter\def\csname GW250927_173041_GSTLALPBNS\endcsname{\reviewed{\ensuremath{<0.01}}}
\expandafter\def\csname GW250929_002732_GSTLALPBNS\endcsname{\reviewed{\ensuremath{<0.01}}}
\expandafter\def\csname GW250929_024108_GSTLALPBNS\endcsname{\reviewed{\ensuremath{<0.01}}}
\expandafter\def\csname GW251006_233717_GSTLALPBNS\endcsname{\reviewed{\text{--}}}
\expandafter\def\csname GW251007_073016_GSTLALPBNS\endcsname{\reviewed{\text{--}}}
\expandafter\def\csname GW251013_024414_GSTLALPBNS\endcsname{\reviewed{\ensuremath{<0.01}}}
\expandafter\def\csname GW251014_113323_GSTLALPBNS\endcsname{\reviewed{\ensuremath{<0.01}}}
\expandafter\def\csname GW251016_125505_GSTLALPBNS\endcsname{\reviewed{\ensuremath{<0.01}}}
\expandafter\def\csname GW251018_152547_GSTLALPBNS\endcsname{\reviewed{\ensuremath{<0.01}}}
\expandafter\def\csname GW251021_032215_GSTLALPBNS\endcsname{\reviewed{\ensuremath{<0.01}}}
\expandafter\def\csname GW251026_211605_GSTLALPBNS\endcsname{\reviewed{\ensuremath{<0.01}}}
\expandafter\def\csname GW251031_185915_GSTLALPBNS\endcsname{\reviewed{\ensuremath{<0.01}}}
\expandafter\def\csname GW251103_220526_GSTLALPBNS\endcsname{\reviewed{\ensuremath{<0.01}}}
\expandafter\def\csname GW251105_125919_GSTLALPBNS\endcsname{\reviewed{\ensuremath{<0.01}}}
\expandafter\def\csname GW251108_103243_GSTLALPBNS\endcsname{\reviewed{\ensuremath{<0.01}}}
\expandafter\def\csname GW251108_173726_GSTLALPBNS\endcsname{\reviewed{\ensuremath{<0.01}}}
\expandafter\def\csname GW251108_191328_GSTLALPBNS\endcsname{\reviewed{\ensuremath{<0.01}}}
\expandafter\def\csname GW251110_054357_GSTLALPBNS\endcsname{\reviewed{\ensuremath{<0.01}}}
\expandafter\def\csname GW251116_232221_GSTLALPBNS\endcsname{\reviewed{\ensuremath{<0.01}}}
\expandafter\def\csname GW251117_213833_GSTLALPBNS\endcsname{\reviewed{\ensuremath{<0.01}}}
\newcommand{\GSTLALPBNS}[1]{\csname #1_GSTLALPBNS\endcsname}

\expandafter\def\csname GW250129_035022_GSTLALPNSBH\endcsname{\reviewed{\ensuremath{<0.01}}}
\expandafter\def\csname GW250129_170803_GSTLALPNSBH\endcsname{\reviewed{\ensuremath{<0.01}}}
\expandafter\def\csname GW250131_031041_GSTLALPNSBH\endcsname{\reviewed{\ensuremath{<0.01}}}
\expandafter\def\csname GW250202_184902_GSTLALPNSBH\endcsname{\reviewed{\ensuremath{<0.01}}}
\expandafter\def\csname GW250204_052240_GSTLALPNSBH\endcsname{\reviewed{\ensuremath{<0.01}}}
\expandafter\def\csname GW250204_055259_GSTLALPNSBH\endcsname{\reviewed{\ensuremath{<0.01}}}
\expandafter\def\csname GW250205_103541_GSTLALPNSBH\endcsname{\reviewed{\ensuremath{<0.01}}}
\expandafter\def\csname GW250205_215215_GSTLALPNSBH\endcsname{\reviewed{\ensuremath{<0.01}}}
\expandafter\def\csname GW250206_212530_GSTLALPNSBH\endcsname{\reviewed{0.01}}
\expandafter\def\csname GW250207_115645_GSTLALPNSBH\endcsname{\reviewed{\ensuremath{<0.01}}}
\expandafter\def\csname GW250207_160944_GSTLALPNSBH\endcsname{\reviewed{\ensuremath{<0.01}}}
\expandafter\def\csname GW250208_035106_GSTLALPNSBH\endcsname{\reviewed{\ensuremath{<0.01}}}
\expandafter\def\csname GW250208_112702_GSTLALPNSBH\endcsname{\reviewed{\ensuremath{<0.01}}}
\expandafter\def\csname GW250209_211438_GSTLALPNSBH\endcsname{\reviewed{\ensuremath{<0.01}}}
\expandafter\def\csname GW250210_123213_GSTLALPNSBH\endcsname{\reviewed{\ensuremath{<0.01}}}
\expandafter\def\csname GW250211_022546_GSTLALPNSBH\endcsname{\reviewed{\ensuremath{<0.01}}}
\expandafter\def\csname GW250211_043543_GSTLALPNSBH\endcsname{\reviewed{\ensuremath{<0.01}}}
\expandafter\def\csname GW250213_151127_GSTLALPNSBH\endcsname{\reviewed{\ensuremath{<0.01}}}
\expandafter\def\csname GW250226_224838_GSTLALPNSBH\endcsname{\reviewed{\ensuremath{<0.01}}}
\expandafter\def\csname GW250227_001245_GSTLALPNSBH\endcsname{\reviewed{\ensuremath{<0.01}}}
\expandafter\def\csname GW250228_013839_GSTLALPNSBH\endcsname{\reviewed{\ensuremath{<0.01}}}
\expandafter\def\csname GW250304_014131_GSTLALPNSBH\endcsname{\reviewed{\ensuremath{<0.01}}}
\expandafter\def\csname GW250304_062245_GSTLALPNSBH\endcsname{\reviewed{\ensuremath{<0.01}}}
\expandafter\def\csname GW250313_022623_GSTLALPNSBH\endcsname{\reviewed{\ensuremath{<0.01}}}
\expandafter\def\csname GW250315_015805_GSTLALPNSBH\endcsname{\reviewed{\ensuremath{<0.01}}}
\expandafter\def\csname GW250319_062536_GSTLALPNSBH\endcsname{\reviewed{\ensuremath{<0.01}}}
\expandafter\def\csname GW250319_125814_GSTLALPNSBH\endcsname{\reviewed{\ensuremath{<0.01}}}
\expandafter\def\csname GW250321_024326_GSTLALPNSBH\endcsname{\reviewed{\ensuremath{<0.01}}}
\expandafter\def\csname GW250326_015406_GSTLALPNSBH\endcsname{\reviewed{\ensuremath{<0.01}}}
\expandafter\def\csname GW250327_015331_GSTLALPNSBH\endcsname{\reviewed{\ensuremath{<0.01}}}
\expandafter\def\csname GW250328_054027_GSTLALPNSBH\endcsname{\reviewed{\ensuremath{<0.01}}}
\expandafter\def\csname GW250331_013448_GSTLALPNSBH\endcsname{\reviewed{\ensuremath{<0.01}}}
\expandafter\def\csname GW250619_203353_GSTLALPNSBH\endcsname{\reviewed{\ensuremath{<0.01}}}
\expandafter\def\csname GW250628_182319_GSTLALPNSBH\endcsname{\reviewed{\ensuremath{<0.01}}}
\expandafter\def\csname GW250629_055036_GSTLALPNSBH\endcsname{\reviewed{\ensuremath{<0.01}}}
\expandafter\def\csname GW250629_121304_GSTLALPNSBH\endcsname{\reviewed{\ensuremath{<0.01}}}
\expandafter\def\csname GW250701_203440_GSTLALPNSBH\endcsname{\reviewed{\ensuremath{<0.01}}}
\expandafter\def\csname GW250701_231746_GSTLALPNSBH\endcsname{\reviewed{\ensuremath{<0.01}}}
\expandafter\def\csname GW250702_133200_GSTLALPNSBH\endcsname{\reviewed{\ensuremath{<0.01}}}
\expandafter\def\csname GW250704_043048_GSTLALPNSBH\endcsname{\reviewed{\ensuremath{<0.01}}}
\expandafter\def\csname GW250704_132820_GSTLALPNSBH\endcsname{\reviewed{\ensuremath{<0.01}}}
\expandafter\def\csname GW250705_162956_GSTLALPNSBH\endcsname{\reviewed{\ensuremath{<0.01}}}
\expandafter\def\csname GW250711_032725_GSTLALPNSBH\endcsname{\reviewed{\ensuremath{<0.01}}}
\expandafter\def\csname GW250711_064646_GSTLALPNSBH\endcsname{\reviewed{\text{--}}}
\expandafter\def\csname GW250712_142532_GSTLALPNSBH\endcsname{\reviewed{\ensuremath{<0.01}}}
\expandafter\def\csname GW250717_090104_GSTLALPNSBH\endcsname{\reviewed{\ensuremath{<0.01}}}
\expandafter\def\csname GW250725_040944_GSTLALPNSBH\endcsname{\reviewed{\ensuremath{<0.01}}}
\expandafter\def\csname GW250725_042050_GSTLALPNSBH\endcsname{\reviewed{\ensuremath{<0.01}}}
\expandafter\def\csname GW250726_082815_GSTLALPNSBH\endcsname{\reviewed{\ensuremath{<0.01}}}
\expandafter\def\csname GW250727_180329_GSTLALPNSBH\endcsname{\reviewed{\ensuremath{<0.01}}}
\expandafter\def\csname GW250727_200148_GSTLALPNSBH\endcsname{\reviewed{\ensuremath{<0.01}}}
\expandafter\def\csname GW250727_220426_GSTLALPNSBH\endcsname{\reviewed{\ensuremath{<0.01}}}
\expandafter\def\csname GW250802_202512_GSTLALPNSBH\endcsname{\reviewed{\ensuremath{<0.01}}}
\expandafter\def\csname GW250802_223937_GSTLALPNSBH\endcsname{\reviewed{\ensuremath{<0.01}}}
\expandafter\def\csname GW250804_005531_GSTLALPNSBH\endcsname{\reviewed{\text{--}}}
\expandafter\def\csname GW250805_134908_GSTLALPNSBH\endcsname{\reviewed{\text{--}}}
\expandafter\def\csname GW250806_074831_GSTLALPNSBH\endcsname{\reviewed{\ensuremath{<0.01}}}
\expandafter\def\csname GW250810_024336_GSTLALPNSBH\endcsname{\reviewed{\ensuremath{<0.01}}}
\expandafter\def\csname GW250810_091103_GSTLALPNSBH\endcsname{\reviewed{\text{--}}}
\expandafter\def\csname GW250810_142357_GSTLALPNSBH\endcsname{\reviewed{\ensuremath{<0.01}}}
\expandafter\def\csname GW250813_021200_GSTLALPNSBH\endcsname{\reviewed{\ensuremath{<0.01}}}
\expandafter\def\csname GW250815_155141_GSTLALPNSBH\endcsname{\reviewed{\ensuremath{<0.01}}}
\expandafter\def\csname GW250816_090243_GSTLALPNSBH\endcsname{\reviewed{\text{--}}}
\expandafter\def\csname GW250818_020858_GSTLALPNSBH\endcsname{\reviewed{\ensuremath{<0.01}}}
\expandafter\def\csname GW250827_012757_GSTLALPNSBH\endcsname{\reviewed{\ensuremath{<0.01}}}
\expandafter\def\csname GW250827_224940_GSTLALPNSBH\endcsname{\reviewed{\ensuremath{<0.01}}}
\expandafter\def\csname GW250830_032709_GSTLALPNSBH\endcsname{\reviewed{\ensuremath{<0.01}}}
\expandafter\def\csname GW250830_102418_GSTLALPNSBH\endcsname{\reviewed{\ensuremath{<0.01}}}
\expandafter\def\csname GW250901_185941_GSTLALPNSBH\endcsname{\reviewed{\ensuremath{<0.01}}}
\expandafter\def\csname GW250903_191818_GSTLALPNSBH\endcsname{\reviewed{\ensuremath{<0.01}}}
\expandafter\def\csname GW250904_033307_GSTLALPNSBH\endcsname{\reviewed{\ensuremath{<0.01}}}
\expandafter\def\csname GW250904_102208_GSTLALPNSBH\endcsname{\reviewed{\ensuremath{<0.01}}}
\expandafter\def\csname GW250904_134952_GSTLALPNSBH\endcsname{\reviewed{\ensuremath{<0.01}}}
\expandafter\def\csname GW250906_122359_GSTLALPNSBH\endcsname{\reviewed{\ensuremath{<0.01}}}
\expandafter\def\csname GW250908_143428_GSTLALPNSBH\endcsname{\reviewed{\ensuremath{<0.01}}}
\expandafter\def\csname GW250911_074639_GSTLALPNSBH\endcsname{\reviewed{\ensuremath{<0.01}}}
\expandafter\def\csname GW250912_064008_GSTLALPNSBH\endcsname{\reviewed{\ensuremath{<0.01}}}
\expandafter\def\csname GW250912_200417_GSTLALPNSBH\endcsname{\reviewed{\ensuremath{<0.01}}}
\expandafter\def\csname GW250917_132154_GSTLALPNSBH\endcsname{\reviewed{\ensuremath{<0.01}}}
\expandafter\def\csname GW250926_021111_GSTLALPNSBH\endcsname{\reviewed{\ensuremath{<0.01}}}
\expandafter\def\csname GW250927_152448_GSTLALPNSBH\endcsname{\reviewed{\ensuremath{<0.01}}}
\expandafter\def\csname GW250927_173041_GSTLALPNSBH\endcsname{\reviewed{\ensuremath{<0.01}}}
\expandafter\def\csname GW250929_002732_GSTLALPNSBH\endcsname{\reviewed{\ensuremath{<0.01}}}
\expandafter\def\csname GW250929_024108_GSTLALPNSBH\endcsname{\reviewed{\ensuremath{<0.01}}}
\expandafter\def\csname GW251006_233717_GSTLALPNSBH\endcsname{\reviewed{\text{--}}}
\expandafter\def\csname GW251007_073016_GSTLALPNSBH\endcsname{\reviewed{\text{--}}}
\expandafter\def\csname GW251013_024414_GSTLALPNSBH\endcsname{\reviewed{\ensuremath{<0.01}}}
\expandafter\def\csname GW251014_113323_GSTLALPNSBH\endcsname{\reviewed{\ensuremath{<0.01}}}
\expandafter\def\csname GW251016_125505_GSTLALPNSBH\endcsname{\reviewed{\ensuremath{<0.01}}}
\expandafter\def\csname GW251018_152547_GSTLALPNSBH\endcsname{\reviewed{\ensuremath{<0.01}}}
\expandafter\def\csname GW251021_032215_GSTLALPNSBH\endcsname{\reviewed{\ensuremath{<0.01}}}
\expandafter\def\csname GW251026_211605_GSTLALPNSBH\endcsname{\reviewed{\ensuremath{<0.01}}}
\expandafter\def\csname GW251031_185915_GSTLALPNSBH\endcsname{\reviewed{\ensuremath{<0.01}}}
\expandafter\def\csname GW251103_220526_GSTLALPNSBH\endcsname{\reviewed{\ensuremath{<0.01}}}
\expandafter\def\csname GW251105_125919_GSTLALPNSBH\endcsname{\reviewed{\ensuremath{<0.01}}}
\expandafter\def\csname GW251108_103243_GSTLALPNSBH\endcsname{\reviewed{\ensuremath{<0.01}}}
\expandafter\def\csname GW251108_173726_GSTLALPNSBH\endcsname{\reviewed{\ensuremath{<0.01}}}
\expandafter\def\csname GW251108_191328_GSTLALPNSBH\endcsname{\reviewed{\ensuremath{<0.01}}}
\expandafter\def\csname GW251110_054357_GSTLALPNSBH\endcsname{\reviewed{\ensuremath{<0.01}}}
\expandafter\def\csname GW251116_232221_GSTLALPNSBH\endcsname{\reviewed{\ensuremath{<0.01}}}
\expandafter\def\csname GW251117_213833_GSTLALPNSBH\endcsname{\reviewed{\ensuremath{<0.01}}}
\newcommand{\GSTLALPNSBH}[1]{\csname #1_GSTLALPNSBH\endcsname}

\expandafter\def\csname GW250129_035022_MBTAPTERRES\endcsname{\reviewed{\text{--}}}
\expandafter\def\csname GW250129_170803_MBTAPTERRES\endcsname{\reviewed{\text{--}}}
\expandafter\def\csname GW250131_031041_MBTAPTERRES\endcsname{\reviewed{\text{--}}}
\expandafter\def\csname GW250202_184902_MBTAPTERRES\endcsname{\reviewed{0.677242845}}
\expandafter\def\csname GW250204_052240_MBTAPTERRES\endcsname{\reviewed{0.420965598}}
\expandafter\def\csname GW250204_055259_MBTAPTERRES\endcsname{\reviewed{3.855e-06}}
\expandafter\def\csname GW250205_103541_MBTAPTERRES\endcsname{\reviewed{1e-09}}
\expandafter\def\csname GW250205_215215_MBTAPTERRES\endcsname{\reviewed{0.351234452}}
\expandafter\def\csname GW250206_212530_MBTAPTERRES\endcsname{\reviewed{0.250696408}}
\expandafter\def\csname GW250207_115645_MBTAPTERRES\endcsname{\reviewed{0.0}}
\expandafter\def\csname GW250207_160944_MBTAPTERRES\endcsname{\reviewed{0.536071228}}
\expandafter\def\csname GW250208_035106_MBTAPTERRES\endcsname{\reviewed{0.475236648}}
\expandafter\def\csname GW250208_112702_MBTAPTERRES\endcsname{\reviewed{0.39887241}}
\expandafter\def\csname GW250209_211438_MBTAPTERRES\endcsname{\reviewed{0.729663852}}
\expandafter\def\csname GW250210_123213_MBTAPTERRES\endcsname{\reviewed{\text{--}}}
\expandafter\def\csname GW250211_022546_MBTAPTERRES\endcsname{\reviewed{6e-09}}
\expandafter\def\csname GW250211_043543_MBTAPTERRES\endcsname{\reviewed{0.506925896}}
\expandafter\def\csname GW250213_151127_MBTAPTERRES\endcsname{\reviewed{0.000136911}}
\expandafter\def\csname GW250226_224838_MBTAPTERRES\endcsname{\reviewed{0.004286672}}
\expandafter\def\csname GW250227_001245_MBTAPTERRES\endcsname{\reviewed{0.003345638}}
\expandafter\def\csname GW250228_013839_MBTAPTERRES\endcsname{\reviewed{\text{--}}}
\expandafter\def\csname GW250304_014131_MBTAPTERRES\endcsname{\reviewed{0.059956978}}
\expandafter\def\csname GW250304_062245_MBTAPTERRES\endcsname{\reviewed{0.102460685}}
\expandafter\def\csname GW250313_022623_MBTAPTERRES\endcsname{\reviewed{\text{--}}}
\expandafter\def\csname GW250315_015805_MBTAPTERRES\endcsname{\reviewed{\text{--}}}
\expandafter\def\csname GW250319_062536_MBTAPTERRES\endcsname{\reviewed{0.287853871}}
\expandafter\def\csname GW250319_125814_MBTAPTERRES\endcsname{\reviewed{0.931621309}}
\expandafter\def\csname GW250321_024326_MBTAPTERRES\endcsname{\reviewed{0.977483198}}
\expandafter\def\csname GW250326_015406_MBTAPTERRES\endcsname{\reviewed{0.021916833}}
\expandafter\def\csname GW250327_015331_MBTAPTERRES\endcsname{\reviewed{0.05267701}}
\expandafter\def\csname GW250328_054027_MBTAPTERRES\endcsname{\reviewed{0.0}}
\expandafter\def\csname GW250331_013448_MBTAPTERRES\endcsname{\reviewed{2.68e-07}}
\expandafter\def\csname GW250619_203353_MBTAPTERRES\endcsname{\reviewed{\text{--}}}
\expandafter\def\csname GW250628_182319_MBTAPTERRES\endcsname{\reviewed{0.0}}
\expandafter\def\csname GW250629_055036_MBTAPTERRES\endcsname{\reviewed{0.053050958}}
\expandafter\def\csname GW250629_121304_MBTAPTERRES\endcsname{\reviewed{0.042696629}}
\expandafter\def\csname GW250701_203440_MBTAPTERRES\endcsname{\reviewed{0.0}}
\expandafter\def\csname GW250701_231746_MBTAPTERRES\endcsname{\reviewed{1.07e-07}}
\expandafter\def\csname GW250702_133200_MBTAPTERRES\endcsname{\reviewed{0.424222168}}
\expandafter\def\csname GW250704_043048_MBTAPTERRES\endcsname{\reviewed{0.0}}
\expandafter\def\csname GW250704_132820_MBTAPTERRES\endcsname{\reviewed{0.276267822}}
\expandafter\def\csname GW250705_162956_MBTAPTERRES\endcsname{\reviewed{4.2997e-05}}
\expandafter\def\csname GW250711_032725_MBTAPTERRES\endcsname{\reviewed{0.066261914}}
\expandafter\def\csname GW250711_064646_MBTAPTERRES\endcsname{\reviewed{\text{--}}}
\expandafter\def\csname GW250712_142532_MBTAPTERRES\endcsname{\reviewed{1.2773e-05}}
\expandafter\def\csname GW250717_090104_MBTAPTERRES\endcsname{\reviewed{0.673952779}}
\expandafter\def\csname GW250725_040944_MBTAPTERRES\endcsname{\reviewed{2.25e-07}}
\expandafter\def\csname GW250725_042050_MBTAPTERRES\endcsname{\reviewed{0.037233749}}
\expandafter\def\csname GW250726_082815_MBTAPTERRES\endcsname{\reviewed{0.001238833}}
\expandafter\def\csname GW250727_180329_MBTAPTERRES\endcsname{\reviewed{0.0}}
\expandafter\def\csname GW250727_200148_MBTAPTERRES\endcsname{\reviewed{0.001806593}}
\expandafter\def\csname GW250727_220426_MBTAPTERRES\endcsname{\reviewed{0.341154956}}
\expandafter\def\csname GW250802_202512_MBTAPTERRES\endcsname{\reviewed{0.284302005}}
\expandafter\def\csname GW250802_223937_MBTAPTERRES\endcsname{\reviewed{0.82484097}}
\expandafter\def\csname GW250804_005531_MBTAPTERRES\endcsname{\reviewed{\text{--}}}
\expandafter\def\csname GW250805_134908_MBTAPTERRES\endcsname{\reviewed{0.165045524}}
\expandafter\def\csname GW250806_074831_MBTAPTERRES\endcsname{\reviewed{\text{--}}}
\expandafter\def\csname GW250810_024336_MBTAPTERRES\endcsname{\reviewed{0.69373297}}
\expandafter\def\csname GW250810_091103_MBTAPTERRES\endcsname{\reviewed{\text{--}}}
\expandafter\def\csname GW250810_142357_MBTAPTERRES\endcsname{\reviewed{0.078803244}}
\expandafter\def\csname GW250813_021200_MBTAPTERRES\endcsname{\reviewed{2.0378e-05}}
\expandafter\def\csname GW250815_155141_MBTAPTERRES\endcsname{\reviewed{\text{--}}}
\expandafter\def\csname GW250816_090243_MBTAPTERRES\endcsname{\reviewed{\text{--}}}
\expandafter\def\csname GW250818_020858_MBTAPTERRES\endcsname{\reviewed{1.414e-06}}
\expandafter\def\csname GW250827_012757_MBTAPTERRES\endcsname{\reviewed{0.001382389}}
\expandafter\def\csname GW250827_224940_MBTAPTERRES\endcsname{\reviewed{1.3017e-05}}
\expandafter\def\csname GW250830_032709_MBTAPTERRES\endcsname{\reviewed{0.124813284}}
\expandafter\def\csname GW250830_102418_MBTAPTERRES\endcsname{\reviewed{0.0}}
\expandafter\def\csname GW250901_185941_MBTAPTERRES\endcsname{\reviewed{0.167114667}}
\expandafter\def\csname GW250903_191818_MBTAPTERRES\endcsname{\reviewed{0.908049727}}
\expandafter\def\csname GW250904_033307_MBTAPTERRES\endcsname{\reviewed{0.013702921}}
\expandafter\def\csname GW250904_102208_MBTAPTERRES\endcsname{\reviewed{0.000231006}}
\expandafter\def\csname GW250904_134952_MBTAPTERRES\endcsname{\reviewed{0.001988784}}
\expandafter\def\csname GW250906_122359_MBTAPTERRES\endcsname{\reviewed{2e-09}}
\expandafter\def\csname GW250908_143428_MBTAPTERRES\endcsname{\reviewed{0.961134492}}
\expandafter\def\csname GW250911_074639_MBTAPTERRES\endcsname{\reviewed{1e-08}}
\expandafter\def\csname GW250912_064008_MBTAPTERRES\endcsname{\reviewed{0.164758149}}
\expandafter\def\csname GW250912_200417_MBTAPTERRES\endcsname{\reviewed{\text{--}}}
\expandafter\def\csname GW250917_132154_MBTAPTERRES\endcsname{\reviewed{0.005241935}}
\expandafter\def\csname GW250926_021111_MBTAPTERRES\endcsname{\reviewed{0.697472742}}
\expandafter\def\csname GW250927_152448_MBTAPTERRES\endcsname{\reviewed{\text{--}}}
\expandafter\def\csname GW250927_173041_MBTAPTERRES\endcsname{\reviewed{0.642128053}}
\expandafter\def\csname GW250929_002732_MBTAPTERRES\endcsname{\reviewed{0.577568287}}
\expandafter\def\csname GW250929_024108_MBTAPTERRES\endcsname{\reviewed{0.587259417}}
\expandafter\def\csname GW251006_233717_MBTAPTERRES\endcsname{\reviewed{0.0}}
\expandafter\def\csname GW251007_073016_MBTAPTERRES\endcsname{\reviewed{0.207735086}}
\expandafter\def\csname GW251013_024414_MBTAPTERRES\endcsname{\reviewed{0.011486131}}
\expandafter\def\csname GW251014_113323_MBTAPTERRES\endcsname{\reviewed{0.0}}
\expandafter\def\csname GW251016_125505_MBTAPTERRES\endcsname{\reviewed{\text{--}}}
\expandafter\def\csname GW251018_152547_MBTAPTERRES\endcsname{\reviewed{0.002630101}}
\expandafter\def\csname GW251021_032215_MBTAPTERRES\endcsname{\reviewed{0.02300012}}
\expandafter\def\csname GW251026_211605_MBTAPTERRES\endcsname{\reviewed{2e-09}}
\expandafter\def\csname GW251031_185915_MBTAPTERRES\endcsname{\reviewed{0.002830517}}
\expandafter\def\csname GW251103_220526_MBTAPTERRES\endcsname{\reviewed{0.109348631}}
\expandafter\def\csname GW251105_125919_MBTAPTERRES\endcsname{\reviewed{4.8989e-05}}
\expandafter\def\csname GW251108_103243_MBTAPTERRES\endcsname{\reviewed{0.000804692}}
\expandafter\def\csname GW251108_173726_MBTAPTERRES\endcsname{\reviewed{\text{--}}}
\expandafter\def\csname GW251108_191328_MBTAPTERRES\endcsname{\reviewed{0.003175363}}
\expandafter\def\csname GW251110_054357_MBTAPTERRES\endcsname{\reviewed{0.849812729}}
\expandafter\def\csname GW251116_232221_MBTAPTERRES\endcsname{\reviewed{0.0}}
\expandafter\def\csname GW251117_213833_MBTAPTERRES\endcsname{\reviewed{2.19e-07}}

\expandafter\def\csname GW250129_035022_MBTAPASTRO\endcsname{\reviewed{\text{--}}}
\expandafter\def\csname GW250129_170803_MBTAPASTRO\endcsname{\reviewed{\text{--}}}
\expandafter\def\csname GW250131_031041_MBTAPASTRO\endcsname{\reviewed{\text{--}}}
\expandafter\def\csname GW250202_184902_MBTAPASTRO\endcsname{\reviewed{0.32}}
\expandafter\def\csname GW250204_052240_MBTAPASTRO\endcsname{\reviewed{0.58}}
\expandafter\def\csname GW250204_055259_MBTAPASTRO\endcsname{\reviewed{\ensuremath{>0.99}}}
\expandafter\def\csname GW250205_103541_MBTAPASTRO\endcsname{\reviewed{\ensuremath{>0.99}}}
\expandafter\def\csname GW250205_215215_MBTAPASTRO\endcsname{\reviewed{0.65}}
\expandafter\def\csname GW250206_212530_MBTAPASTRO\endcsname{\reviewed{0.75}}
\expandafter\def\csname GW250207_115645_MBTAPASTRO\endcsname{\reviewed{\ensuremath{>0.99}}}
\expandafter\def\csname GW250207_160944_MBTAPASTRO\endcsname{\reviewed{0.46}}
\expandafter\def\csname GW250208_035106_MBTAPASTRO\endcsname{\reviewed{0.52}}
\expandafter\def\csname GW250208_112702_MBTAPASTRO\endcsname{\reviewed{0.60}}
\expandafter\def\csname GW250209_211438_MBTAPASTRO\endcsname{\reviewed{0.27}}
\expandafter\def\csname GW250210_123213_MBTAPASTRO\endcsname{\reviewed{\text{--}}}
\expandafter\def\csname GW250211_022546_MBTAPASTRO\endcsname{\reviewed{\ensuremath{>0.99}}}
\expandafter\def\csname GW250211_043543_MBTAPASTRO\endcsname{\reviewed{0.49}}
\expandafter\def\csname GW250213_151127_MBTAPASTRO\endcsname{\reviewed{\ensuremath{>0.99}}}
\expandafter\def\csname GW250226_224838_MBTAPASTRO\endcsname{\reviewed{\ensuremath{>0.99}}}
\expandafter\def\csname GW250227_001245_MBTAPASTRO\endcsname{\reviewed{\ensuremath{>0.99}}}
\expandafter\def\csname GW250228_013839_MBTAPASTRO\endcsname{\reviewed{\text{--}}}
\expandafter\def\csname GW250304_014131_MBTAPASTRO\endcsname{\reviewed{0.94}}
\expandafter\def\csname GW250304_062245_MBTAPASTRO\endcsname{\reviewed{0.90}}
\expandafter\def\csname GW250313_022623_MBTAPASTRO\endcsname{\reviewed{\text{--}}}
\expandafter\def\csname GW250315_015805_MBTAPASTRO\endcsname{\reviewed{\text{--}}}
\expandafter\def\csname GW250319_062536_MBTAPASTRO\endcsname{\reviewed{0.71}}
\expandafter\def\csname GW250319_125814_MBTAPASTRO\endcsname{\reviewed{0.07}}
\expandafter\def\csname GW250321_024326_MBTAPASTRO\endcsname{\reviewed{0.02}}
\expandafter\def\csname GW250326_015406_MBTAPASTRO\endcsname{\reviewed{0.98}}
\expandafter\def\csname GW250327_015331_MBTAPASTRO\endcsname{\reviewed{0.95}}
\expandafter\def\csname GW250328_054027_MBTAPASTRO\endcsname{\reviewed{\ensuremath{>0.99}}}
\expandafter\def\csname GW250331_013448_MBTAPASTRO\endcsname{\reviewed{\ensuremath{>0.99}}}
\expandafter\def\csname GW250619_203353_MBTAPASTRO\endcsname{\reviewed{\text{--}}}
\expandafter\def\csname GW250628_182319_MBTAPASTRO\endcsname{\reviewed{\ensuremath{>0.99}}}
\expandafter\def\csname GW250629_055036_MBTAPASTRO\endcsname{\reviewed{0.95}}
\expandafter\def\csname GW250629_121304_MBTAPASTRO\endcsname{\reviewed{0.96}}
\expandafter\def\csname GW250701_203440_MBTAPASTRO\endcsname{\reviewed{\ensuremath{>0.99}}}
\expandafter\def\csname GW250701_231746_MBTAPASTRO\endcsname{\reviewed{\ensuremath{>0.99}}}
\expandafter\def\csname GW250702_133200_MBTAPASTRO\endcsname{\reviewed{0.58}}
\expandafter\def\csname GW250704_043048_MBTAPASTRO\endcsname{\reviewed{\ensuremath{>0.99}}}
\expandafter\def\csname GW250704_132820_MBTAPASTRO\endcsname{\reviewed{0.72}}
\expandafter\def\csname GW250705_162956_MBTAPASTRO\endcsname{\reviewed{\ensuremath{>0.99}}}
\expandafter\def\csname GW250711_032725_MBTAPASTRO\endcsname{\reviewed{0.93}}
\expandafter\def\csname GW250711_064646_MBTAPASTRO\endcsname{\reviewed{\text{--}}}
\expandafter\def\csname GW250712_142532_MBTAPASTRO\endcsname{\reviewed{\ensuremath{>0.99}}}
\expandafter\def\csname GW250717_090104_MBTAPASTRO\endcsname{\reviewed{0.33}}
\expandafter\def\csname GW250725_040944_MBTAPASTRO\endcsname{\reviewed{\ensuremath{>0.99}}}
\expandafter\def\csname GW250725_042050_MBTAPASTRO\endcsname{\reviewed{0.96}}
\expandafter\def\csname GW250726_082815_MBTAPASTRO\endcsname{\reviewed{\ensuremath{>0.99}}}
\expandafter\def\csname GW250727_180329_MBTAPASTRO\endcsname{\reviewed{\ensuremath{>0.99}}}
\expandafter\def\csname GW250727_200148_MBTAPASTRO\endcsname{\reviewed{\ensuremath{>0.99}}}
\expandafter\def\csname GW250727_220426_MBTAPASTRO\endcsname{\reviewed{0.66}}
\expandafter\def\csname GW250802_202512_MBTAPASTRO\endcsname{\reviewed{0.72}}
\expandafter\def\csname GW250802_223937_MBTAPASTRO\endcsname{\reviewed{0.18}}
\expandafter\def\csname GW250804_005531_MBTAPASTRO\endcsname{\reviewed{\text{--}}}
\expandafter\def\csname GW250805_134908_MBTAPASTRO\endcsname{\reviewed{0.83}}
\expandafter\def\csname GW250806_074831_MBTAPASTRO\endcsname{\reviewed{\text{--}}}
\expandafter\def\csname GW250810_024336_MBTAPASTRO\endcsname{\reviewed{0.31}}
\expandafter\def\csname GW250810_091103_MBTAPASTRO\endcsname{\reviewed{\text{--}}}
\expandafter\def\csname GW250810_142357_MBTAPASTRO\endcsname{\reviewed{0.92}}
\expandafter\def\csname GW250813_021200_MBTAPASTRO\endcsname{\reviewed{\ensuremath{>0.99}}}
\expandafter\def\csname GW250815_155141_MBTAPASTRO\endcsname{\reviewed{\text{--}}}
\expandafter\def\csname GW250816_090243_MBTAPASTRO\endcsname{\reviewed{\text{--}}}
\expandafter\def\csname GW250818_020858_MBTAPASTRO\endcsname{\reviewed{\ensuremath{>0.99}}}
\expandafter\def\csname GW250827_012757_MBTAPASTRO\endcsname{\reviewed{\ensuremath{>0.99}}}
\expandafter\def\csname GW250827_224940_MBTAPASTRO\endcsname{\reviewed{\ensuremath{>0.99}}}
\expandafter\def\csname GW250830_032709_MBTAPASTRO\endcsname{\reviewed{0.88}}
\expandafter\def\csname GW250830_102418_MBTAPASTRO\endcsname{\reviewed{\ensuremath{>0.99}}}
\expandafter\def\csname GW250901_185941_MBTAPASTRO\endcsname{\reviewed{0.83}}
\expandafter\def\csname GW250903_191818_MBTAPASTRO\endcsname{\reviewed{0.09}}
\expandafter\def\csname GW250904_033307_MBTAPASTRO\endcsname{\reviewed{0.99}}
\expandafter\def\csname GW250904_102208_MBTAPASTRO\endcsname{\reviewed{\ensuremath{>0.99}}}
\expandafter\def\csname GW250904_134952_MBTAPASTRO\endcsname{\reviewed{\ensuremath{>0.99}}}
\expandafter\def\csname GW250906_122359_MBTAPASTRO\endcsname{\reviewed{\ensuremath{>0.99}}}
\expandafter\def\csname GW250908_143428_MBTAPASTRO\endcsname{\reviewed{0.04}}
\expandafter\def\csname GW250911_074639_MBTAPASTRO\endcsname{\reviewed{\ensuremath{>0.99}}}
\expandafter\def\csname GW250912_064008_MBTAPASTRO\endcsname{\reviewed{0.84}}
\expandafter\def\csname GW250912_200417_MBTAPASTRO\endcsname{\reviewed{\text{--}}}
\expandafter\def\csname GW250917_132154_MBTAPASTRO\endcsname{\reviewed{\ensuremath{>0.99}}}
\expandafter\def\csname GW250926_021111_MBTAPASTRO\endcsname{\reviewed{0.30}}
\expandafter\def\csname GW250927_152448_MBTAPASTRO\endcsname{\reviewed{\text{--}}}
\expandafter\def\csname GW250927_173041_MBTAPASTRO\endcsname{\reviewed{0.36}}
\expandafter\def\csname GW250929_002732_MBTAPASTRO\endcsname{\reviewed{0.42}}
\expandafter\def\csname GW250929_024108_MBTAPASTRO\endcsname{\reviewed{0.41}}
\expandafter\def\csname GW251006_233717_MBTAPASTRO\endcsname{\reviewed{\ensuremath{>0.99}}}
\expandafter\def\csname GW251007_073016_MBTAPASTRO\endcsname{\reviewed{0.79}}
\expandafter\def\csname GW251013_024414_MBTAPASTRO\endcsname{\reviewed{0.99}}
\expandafter\def\csname GW251014_113323_MBTAPASTRO\endcsname{\reviewed{\ensuremath{>0.99}}}
\expandafter\def\csname GW251016_125505_MBTAPASTRO\endcsname{\reviewed{\text{--}}}
\expandafter\def\csname GW251018_152547_MBTAPASTRO\endcsname{\reviewed{\ensuremath{>0.99}}}
\expandafter\def\csname GW251021_032215_MBTAPASTRO\endcsname{\reviewed{0.98}}
\expandafter\def\csname GW251026_211605_MBTAPASTRO\endcsname{\reviewed{\ensuremath{>0.99}}}
\expandafter\def\csname GW251031_185915_MBTAPASTRO\endcsname{\reviewed{\ensuremath{>0.99}}}
\expandafter\def\csname GW251103_220526_MBTAPASTRO\endcsname{\reviewed{0.89}}
\expandafter\def\csname GW251105_125919_MBTAPASTRO\endcsname{\reviewed{\ensuremath{>0.99}}}
\expandafter\def\csname GW251108_103243_MBTAPASTRO\endcsname{\reviewed{\ensuremath{>0.99}}}
\expandafter\def\csname GW251108_173726_MBTAPASTRO\endcsname{\reviewed{\text{--}}}
\expandafter\def\csname GW251108_191328_MBTAPASTRO\endcsname{\reviewed{\ensuremath{>0.99}}}
\expandafter\def\csname GW251110_054357_MBTAPASTRO\endcsname{\reviewed{0.15}}
\expandafter\def\csname GW251116_232221_MBTAPASTRO\endcsname{\reviewed{\ensuremath{>0.99}}}
\expandafter\def\csname GW251117_213833_MBTAPASTRO\endcsname{\reviewed{\ensuremath{>0.99}}}
\newcommand{\MBTAPASTRO}[1]{\csname #1_MBTAPASTRO\endcsname}

\expandafter\def\csname GW250129_035022_MBTAMEETSPASTROTHRESH\endcsname{\reviewed{}}
\expandafter\def\csname GW250129_170803_MBTAMEETSPASTROTHRESH\endcsname{\reviewed{}}
\expandafter\def\csname GW250131_031041_MBTAMEETSPASTROTHRESH\endcsname{\reviewed{}}
\expandafter\def\csname GW250202_184902_MBTAMEETSPASTROTHRESH\endcsname{\reviewed{\it }}
\expandafter\def\csname GW250204_052240_MBTAMEETSPASTROTHRESH\endcsname{\reviewed{}}
\expandafter\def\csname GW250204_055259_MBTAMEETSPASTROTHRESH\endcsname{\reviewed{}}
\expandafter\def\csname GW250205_103541_MBTAMEETSPASTROTHRESH\endcsname{\reviewed{}}
\expandafter\def\csname GW250205_215215_MBTAMEETSPASTROTHRESH\endcsname{\reviewed{}}
\expandafter\def\csname GW250206_212530_MBTAMEETSPASTROTHRESH\endcsname{\reviewed{}}
\expandafter\def\csname GW250207_115645_MBTAMEETSPASTROTHRESH\endcsname{\reviewed{}}
\expandafter\def\csname GW250207_160944_MBTAMEETSPASTROTHRESH\endcsname{\reviewed{\it }}
\expandafter\def\csname GW250208_035106_MBTAMEETSPASTROTHRESH\endcsname{\reviewed{}}
\expandafter\def\csname GW250208_112702_MBTAMEETSPASTROTHRESH\endcsname{\reviewed{}}
\expandafter\def\csname GW250209_211438_MBTAMEETSPASTROTHRESH\endcsname{\reviewed{\it }}
\expandafter\def\csname GW250210_123213_MBTAMEETSPASTROTHRESH\endcsname{\reviewed{}}
\expandafter\def\csname GW250211_022546_MBTAMEETSPASTROTHRESH\endcsname{\reviewed{}}
\expandafter\def\csname GW250211_043543_MBTAMEETSPASTROTHRESH\endcsname{\reviewed{\it }}
\expandafter\def\csname GW250213_151127_MBTAMEETSPASTROTHRESH\endcsname{\reviewed{}}
\expandafter\def\csname GW250226_224838_MBTAMEETSPASTROTHRESH\endcsname{\reviewed{}}
\expandafter\def\csname GW250227_001245_MBTAMEETSPASTROTHRESH\endcsname{\reviewed{}}
\expandafter\def\csname GW250228_013839_MBTAMEETSPASTROTHRESH\endcsname{\reviewed{}}
\expandafter\def\csname GW250304_014131_MBTAMEETSPASTROTHRESH\endcsname{\reviewed{}}
\expandafter\def\csname GW250304_062245_MBTAMEETSPASTROTHRESH\endcsname{\reviewed{}}
\expandafter\def\csname GW250313_022623_MBTAMEETSPASTROTHRESH\endcsname{\reviewed{}}
\expandafter\def\csname GW250315_015805_MBTAMEETSPASTROTHRESH\endcsname{\reviewed{}}
\expandafter\def\csname GW250319_062536_MBTAMEETSPASTROTHRESH\endcsname{\reviewed{}}
\expandafter\def\csname GW250319_125814_MBTAMEETSPASTROTHRESH\endcsname{\reviewed{\it }}
\expandafter\def\csname GW250321_024326_MBTAMEETSPASTROTHRESH\endcsname{\reviewed{\it }}
\expandafter\def\csname GW250326_015406_MBTAMEETSPASTROTHRESH\endcsname{\reviewed{}}
\expandafter\def\csname GW250327_015331_MBTAMEETSPASTROTHRESH\endcsname{\reviewed{}}
\expandafter\def\csname GW250328_054027_MBTAMEETSPASTROTHRESH\endcsname{\reviewed{}}
\expandafter\def\csname GW250331_013448_MBTAMEETSPASTROTHRESH\endcsname{\reviewed{}}
\expandafter\def\csname GW250619_203353_MBTAMEETSPASTROTHRESH\endcsname{\reviewed{}}
\expandafter\def\csname GW250628_182319_MBTAMEETSPASTROTHRESH\endcsname{\reviewed{}}
\expandafter\def\csname GW250629_055036_MBTAMEETSPASTROTHRESH\endcsname{\reviewed{}}
\expandafter\def\csname GW250629_121304_MBTAMEETSPASTROTHRESH\endcsname{\reviewed{}}
\expandafter\def\csname GW250701_203440_MBTAMEETSPASTROTHRESH\endcsname{\reviewed{}}
\expandafter\def\csname GW250701_231746_MBTAMEETSPASTROTHRESH\endcsname{\reviewed{}}
\expandafter\def\csname GW250702_133200_MBTAMEETSPASTROTHRESH\endcsname{\reviewed{}}
\expandafter\def\csname GW250704_043048_MBTAMEETSPASTROTHRESH\endcsname{\reviewed{}}
\expandafter\def\csname GW250704_132820_MBTAMEETSPASTROTHRESH\endcsname{\reviewed{}}
\expandafter\def\csname GW250705_162956_MBTAMEETSPASTROTHRESH\endcsname{\reviewed{}}
\expandafter\def\csname GW250711_032725_MBTAMEETSPASTROTHRESH\endcsname{\reviewed{}}
\expandafter\def\csname GW250711_064646_MBTAMEETSPASTROTHRESH\endcsname{\reviewed{}}
\expandafter\def\csname GW250712_142532_MBTAMEETSPASTROTHRESH\endcsname{\reviewed{}}
\expandafter\def\csname GW250717_090104_MBTAMEETSPASTROTHRESH\endcsname{\reviewed{\it }}
\expandafter\def\csname GW250725_040944_MBTAMEETSPASTROTHRESH\endcsname{\reviewed{}}
\expandafter\def\csname GW250725_042050_MBTAMEETSPASTROTHRESH\endcsname{\reviewed{}}
\expandafter\def\csname GW250726_082815_MBTAMEETSPASTROTHRESH\endcsname{\reviewed{}}
\expandafter\def\csname GW250727_180329_MBTAMEETSPASTROTHRESH\endcsname{\reviewed{}}
\expandafter\def\csname GW250727_200148_MBTAMEETSPASTROTHRESH\endcsname{\reviewed{}}
\expandafter\def\csname GW250727_220426_MBTAMEETSPASTROTHRESH\endcsname{\reviewed{}}
\expandafter\def\csname GW250802_202512_MBTAMEETSPASTROTHRESH\endcsname{\reviewed{}}
\expandafter\def\csname GW250802_223937_MBTAMEETSPASTROTHRESH\endcsname{\reviewed{\it }}
\expandafter\def\csname GW250804_005531_MBTAMEETSPASTROTHRESH\endcsname{\reviewed{}}
\expandafter\def\csname GW250805_134908_MBTAMEETSPASTROTHRESH\endcsname{\reviewed{}}
\expandafter\def\csname GW250806_074831_MBTAMEETSPASTROTHRESH\endcsname{\reviewed{}}
\expandafter\def\csname GW250810_024336_MBTAMEETSPASTROTHRESH\endcsname{\reviewed{\it }}
\expandafter\def\csname GW250810_091103_MBTAMEETSPASTROTHRESH\endcsname{\reviewed{}}
\expandafter\def\csname GW250810_142357_MBTAMEETSPASTROTHRESH\endcsname{\reviewed{}}
\expandafter\def\csname GW250813_021200_MBTAMEETSPASTROTHRESH\endcsname{\reviewed{}}
\expandafter\def\csname GW250815_155141_MBTAMEETSPASTROTHRESH\endcsname{\reviewed{}}
\expandafter\def\csname GW250816_090243_MBTAMEETSPASTROTHRESH\endcsname{\reviewed{}}
\expandafter\def\csname GW250818_020858_MBTAMEETSPASTROTHRESH\endcsname{\reviewed{}}
\expandafter\def\csname GW250827_012757_MBTAMEETSPASTROTHRESH\endcsname{\reviewed{}}
\expandafter\def\csname GW250827_224940_MBTAMEETSPASTROTHRESH\endcsname{\reviewed{}}
\expandafter\def\csname GW250830_032709_MBTAMEETSPASTROTHRESH\endcsname{\reviewed{}}
\expandafter\def\csname GW250830_102418_MBTAMEETSPASTROTHRESH\endcsname{\reviewed{}}
\expandafter\def\csname GW250901_185941_MBTAMEETSPASTROTHRESH\endcsname{\reviewed{}}
\expandafter\def\csname GW250903_191818_MBTAMEETSPASTROTHRESH\endcsname{\reviewed{\it }}
\expandafter\def\csname GW250904_033307_MBTAMEETSPASTROTHRESH\endcsname{\reviewed{}}
\expandafter\def\csname GW250904_102208_MBTAMEETSPASTROTHRESH\endcsname{\reviewed{}}
\expandafter\def\csname GW250904_134952_MBTAMEETSPASTROTHRESH\endcsname{\reviewed{}}
\expandafter\def\csname GW250906_122359_MBTAMEETSPASTROTHRESH\endcsname{\reviewed{}}
\expandafter\def\csname GW250908_143428_MBTAMEETSPASTROTHRESH\endcsname{\reviewed{\it }}
\expandafter\def\csname GW250911_074639_MBTAMEETSPASTROTHRESH\endcsname{\reviewed{}}
\expandafter\def\csname GW250912_064008_MBTAMEETSPASTROTHRESH\endcsname{\reviewed{}}
\expandafter\def\csname GW250912_200417_MBTAMEETSPASTROTHRESH\endcsname{\reviewed{}}
\expandafter\def\csname GW250917_132154_MBTAMEETSPASTROTHRESH\endcsname{\reviewed{}}
\expandafter\def\csname GW250926_021111_MBTAMEETSPASTROTHRESH\endcsname{\reviewed{\it }}
\expandafter\def\csname GW250927_152448_MBTAMEETSPASTROTHRESH\endcsname{\reviewed{}}
\expandafter\def\csname GW250927_173041_MBTAMEETSPASTROTHRESH\endcsname{\reviewed{\it }}
\expandafter\def\csname GW250929_002732_MBTAMEETSPASTROTHRESH\endcsname{\reviewed{\it }}
\expandafter\def\csname GW250929_024108_MBTAMEETSPASTROTHRESH\endcsname{\reviewed{\it }}
\expandafter\def\csname GW251006_233717_MBTAMEETSPASTROTHRESH\endcsname{\reviewed{}}
\expandafter\def\csname GW251007_073016_MBTAMEETSPASTROTHRESH\endcsname{\reviewed{}}
\expandafter\def\csname GW251013_024414_MBTAMEETSPASTROTHRESH\endcsname{\reviewed{}}
\expandafter\def\csname GW251014_113323_MBTAMEETSPASTROTHRESH\endcsname{\reviewed{}}
\expandafter\def\csname GW251016_125505_MBTAMEETSPASTROTHRESH\endcsname{\reviewed{}}
\expandafter\def\csname GW251018_152547_MBTAMEETSPASTROTHRESH\endcsname{\reviewed{}}
\expandafter\def\csname GW251021_032215_MBTAMEETSPASTROTHRESH\endcsname{\reviewed{}}
\expandafter\def\csname GW251026_211605_MBTAMEETSPASTROTHRESH\endcsname{\reviewed{}}
\expandafter\def\csname GW251031_185915_MBTAMEETSPASTROTHRESH\endcsname{\reviewed{}}
\expandafter\def\csname GW251103_220526_MBTAMEETSPASTROTHRESH\endcsname{\reviewed{}}
\expandafter\def\csname GW251105_125919_MBTAMEETSPASTROTHRESH\endcsname{\reviewed{}}
\expandafter\def\csname GW251108_103243_MBTAMEETSPASTROTHRESH\endcsname{\reviewed{}}
\expandafter\def\csname GW251108_173726_MBTAMEETSPASTROTHRESH\endcsname{\reviewed{}}
\expandafter\def\csname GW251108_191328_MBTAMEETSPASTROTHRESH\endcsname{\reviewed{}}
\expandafter\def\csname GW251110_054357_MBTAMEETSPASTROTHRESH\endcsname{\reviewed{\it }}
\expandafter\def\csname GW251116_232221_MBTAMEETSPASTROTHRESH\endcsname{\reviewed{}}
\expandafter\def\csname GW251117_213833_MBTAMEETSPASTROTHRESH\endcsname{\reviewed{}}

\expandafter\def\csname GW250129_035022_MBTAPBBH\endcsname{\reviewed{\text{--}}}
\expandafter\def\csname GW250129_170803_MBTAPBBH\endcsname{\reviewed{\text{--}}}
\expandafter\def\csname GW250131_031041_MBTAPBBH\endcsname{\reviewed{\text{--}}}
\expandafter\def\csname GW250202_184902_MBTAPBBH\endcsname{\reviewed{0.32}}
\expandafter\def\csname GW250204_052240_MBTAPBBH\endcsname{\reviewed{0.58}}
\expandafter\def\csname GW250204_055259_MBTAPBBH\endcsname{\reviewed{\ensuremath{>0.99}}}
\expandafter\def\csname GW250205_103541_MBTAPBBH\endcsname{\reviewed{\ensuremath{>0.99}}}
\expandafter\def\csname GW250205_215215_MBTAPBBH\endcsname{\reviewed{0.65}}
\expandafter\def\csname GW250206_212530_MBTAPBBH\endcsname{\reviewed{\ensuremath{<0.01}}}
\expandafter\def\csname GW250207_115645_MBTAPBBH\endcsname{\reviewed{\ensuremath{>0.99}}}
\expandafter\def\csname GW250207_160944_MBTAPBBH\endcsname{\reviewed{0.46}}
\expandafter\def\csname GW250208_035106_MBTAPBBH\endcsname{\reviewed{0.52}}
\expandafter\def\csname GW250208_112702_MBTAPBBH\endcsname{\reviewed{0.60}}
\expandafter\def\csname GW250209_211438_MBTAPBBH\endcsname{\reviewed{0.27}}
\expandafter\def\csname GW250210_123213_MBTAPBBH\endcsname{\reviewed{\text{--}}}
\expandafter\def\csname GW250211_022546_MBTAPBBH\endcsname{\reviewed{\ensuremath{>0.99}}}
\expandafter\def\csname GW250211_043543_MBTAPBBH\endcsname{\reviewed{0.49}}
\expandafter\def\csname GW250213_151127_MBTAPBBH\endcsname{\reviewed{\ensuremath{>0.99}}}
\expandafter\def\csname GW250226_224838_MBTAPBBH\endcsname{\reviewed{\ensuremath{>0.99}}}
\expandafter\def\csname GW250227_001245_MBTAPBBH\endcsname{\reviewed{\ensuremath{>0.99}}}
\expandafter\def\csname GW250228_013839_MBTAPBBH\endcsname{\reviewed{\text{--}}}
\expandafter\def\csname GW250304_014131_MBTAPBBH\endcsname{\reviewed{0.94}}
\expandafter\def\csname GW250304_062245_MBTAPBBH\endcsname{\reviewed{0.90}}
\expandafter\def\csname GW250313_022623_MBTAPBBH\endcsname{\reviewed{\text{--}}}
\expandafter\def\csname GW250315_015805_MBTAPBBH\endcsname{\reviewed{\text{--}}}
\expandafter\def\csname GW250319_062536_MBTAPBBH\endcsname{\reviewed{0.71}}
\expandafter\def\csname GW250319_125814_MBTAPBBH\endcsname{\reviewed{0.07}}
\expandafter\def\csname GW250321_024326_MBTAPBBH\endcsname{\reviewed{0.02}}
\expandafter\def\csname GW250326_015406_MBTAPBBH\endcsname{\reviewed{0.98}}
\expandafter\def\csname GW250327_015331_MBTAPBBH\endcsname{\reviewed{0.95}}
\expandafter\def\csname GW250328_054027_MBTAPBBH\endcsname{\reviewed{\ensuremath{>0.99}}}
\expandafter\def\csname GW250331_013448_MBTAPBBH\endcsname{\reviewed{\ensuremath{>0.99}}}
\expandafter\def\csname GW250619_203353_MBTAPBBH\endcsname{\reviewed{\text{--}}}
\expandafter\def\csname GW250628_182319_MBTAPBBH\endcsname{\reviewed{\ensuremath{>0.99}}}
\expandafter\def\csname GW250629_055036_MBTAPBBH\endcsname{\reviewed{0.95}}
\expandafter\def\csname GW250629_121304_MBTAPBBH\endcsname{\reviewed{0.96}}
\expandafter\def\csname GW250701_203440_MBTAPBBH\endcsname{\reviewed{\ensuremath{>0.99}}}
\expandafter\def\csname GW250701_231746_MBTAPBBH\endcsname{\reviewed{\ensuremath{>0.99}}}
\expandafter\def\csname GW250702_133200_MBTAPBBH\endcsname{\reviewed{0.58}}
\expandafter\def\csname GW250704_043048_MBTAPBBH\endcsname{\reviewed{\ensuremath{>0.99}}}
\expandafter\def\csname GW250704_132820_MBTAPBBH\endcsname{\reviewed{0.72}}
\expandafter\def\csname GW250705_162956_MBTAPBBH\endcsname{\reviewed{\ensuremath{>0.99}}}
\expandafter\def\csname GW250711_032725_MBTAPBBH\endcsname{\reviewed{0.93}}
\expandafter\def\csname GW250711_064646_MBTAPBBH\endcsname{\reviewed{\text{--}}}
\expandafter\def\csname GW250712_142532_MBTAPBBH\endcsname{\reviewed{\ensuremath{>0.99}}}
\expandafter\def\csname GW250717_090104_MBTAPBBH\endcsname{\reviewed{0.33}}
\expandafter\def\csname GW250725_040944_MBTAPBBH\endcsname{\reviewed{\ensuremath{>0.99}}}
\expandafter\def\csname GW250725_042050_MBTAPBBH\endcsname{\reviewed{0.96}}
\expandafter\def\csname GW250726_082815_MBTAPBBH\endcsname{\reviewed{\ensuremath{>0.99}}}
\expandafter\def\csname GW250727_180329_MBTAPBBH\endcsname{\reviewed{\ensuremath{>0.99}}}
\expandafter\def\csname GW250727_200148_MBTAPBBH\endcsname{\reviewed{\ensuremath{>0.99}}}
\expandafter\def\csname GW250727_220426_MBTAPBBH\endcsname{\reviewed{0.66}}
\expandafter\def\csname GW250802_202512_MBTAPBBH\endcsname{\reviewed{0.72}}
\expandafter\def\csname GW250802_223937_MBTAPBBH\endcsname{\reviewed{0.18}}
\expandafter\def\csname GW250804_005531_MBTAPBBH\endcsname{\reviewed{\text{--}}}
\expandafter\def\csname GW250805_134908_MBTAPBBH\endcsname{\reviewed{0.83}}
\expandafter\def\csname GW250806_074831_MBTAPBBH\endcsname{\reviewed{\text{--}}}
\expandafter\def\csname GW250810_024336_MBTAPBBH\endcsname{\reviewed{0.31}}
\expandafter\def\csname GW250810_091103_MBTAPBBH\endcsname{\reviewed{\text{--}}}
\expandafter\def\csname GW250810_142357_MBTAPBBH\endcsname{\reviewed{0.92}}
\expandafter\def\csname GW250813_021200_MBTAPBBH\endcsname{\reviewed{\ensuremath{>0.99}}}
\expandafter\def\csname GW250815_155141_MBTAPBBH\endcsname{\reviewed{\text{--}}}
\expandafter\def\csname GW250816_090243_MBTAPBBH\endcsname{\reviewed{\text{--}}}
\expandafter\def\csname GW250818_020858_MBTAPBBH\endcsname{\reviewed{\ensuremath{>0.99}}}
\expandafter\def\csname GW250827_012757_MBTAPBBH\endcsname{\reviewed{\ensuremath{>0.99}}}
\expandafter\def\csname GW250827_224940_MBTAPBBH\endcsname{\reviewed{\ensuremath{>0.99}}}
\expandafter\def\csname GW250830_032709_MBTAPBBH\endcsname{\reviewed{0.88}}
\expandafter\def\csname GW250830_102418_MBTAPBBH\endcsname{\reviewed{\ensuremath{>0.99}}}
\expandafter\def\csname GW250901_185941_MBTAPBBH\endcsname{\reviewed{0.83}}
\expandafter\def\csname GW250903_191818_MBTAPBBH\endcsname{\reviewed{0.09}}
\expandafter\def\csname GW250904_033307_MBTAPBBH\endcsname{\reviewed{0.99}}
\expandafter\def\csname GW250904_102208_MBTAPBBH\endcsname{\reviewed{\ensuremath{>0.99}}}
\expandafter\def\csname GW250904_134952_MBTAPBBH\endcsname{\reviewed{\ensuremath{>0.99}}}
\expandafter\def\csname GW250906_122359_MBTAPBBH\endcsname{\reviewed{\ensuremath{>0.99}}}
\expandafter\def\csname GW250908_143428_MBTAPBBH\endcsname{\reviewed{0.04}}
\expandafter\def\csname GW250911_074639_MBTAPBBH\endcsname{\reviewed{\ensuremath{>0.99}}}
\expandafter\def\csname GW250912_064008_MBTAPBBH\endcsname{\reviewed{0.84}}
\expandafter\def\csname GW250912_200417_MBTAPBBH\endcsname{\reviewed{\text{--}}}
\expandafter\def\csname GW250917_132154_MBTAPBBH\endcsname{\reviewed{\ensuremath{>0.99}}}
\expandafter\def\csname GW250926_021111_MBTAPBBH\endcsname{\reviewed{0.30}}
\expandafter\def\csname GW250927_152448_MBTAPBBH\endcsname{\reviewed{\text{--}}}
\expandafter\def\csname GW250927_173041_MBTAPBBH\endcsname{\reviewed{0.36}}
\expandafter\def\csname GW250929_002732_MBTAPBBH\endcsname{\reviewed{0.42}}
\expandafter\def\csname GW250929_024108_MBTAPBBH\endcsname{\reviewed{0.41}}
\expandafter\def\csname GW251006_233717_MBTAPBBH\endcsname{\reviewed{\ensuremath{>0.99}}}
\expandafter\def\csname GW251007_073016_MBTAPBBH\endcsname{\reviewed{0.79}}
\expandafter\def\csname GW251013_024414_MBTAPBBH\endcsname{\reviewed{0.99}}
\expandafter\def\csname GW251014_113323_MBTAPBBH\endcsname{\reviewed{\ensuremath{>0.99}}}
\expandafter\def\csname GW251016_125505_MBTAPBBH\endcsname{\reviewed{\text{--}}}
\expandafter\def\csname GW251018_152547_MBTAPBBH\endcsname{\reviewed{\ensuremath{>0.99}}}
\expandafter\def\csname GW251021_032215_MBTAPBBH\endcsname{\reviewed{0.98}}
\expandafter\def\csname GW251026_211605_MBTAPBBH\endcsname{\reviewed{\ensuremath{>0.99}}}
\expandafter\def\csname GW251031_185915_MBTAPBBH\endcsname{\reviewed{\ensuremath{>0.99}}}
\expandafter\def\csname GW251103_220526_MBTAPBBH\endcsname{\reviewed{0.89}}
\expandafter\def\csname GW251105_125919_MBTAPBBH\endcsname{\reviewed{\ensuremath{>0.99}}}
\expandafter\def\csname GW251108_103243_MBTAPBBH\endcsname{\reviewed{\ensuremath{>0.99}}}
\expandafter\def\csname GW251108_173726_MBTAPBBH\endcsname{\reviewed{\text{--}}}
\expandafter\def\csname GW251108_191328_MBTAPBBH\endcsname{\reviewed{\ensuremath{>0.99}}}
\expandafter\def\csname GW251110_054357_MBTAPBBH\endcsname{\reviewed{0.15}}
\expandafter\def\csname GW251116_232221_MBTAPBBH\endcsname{\reviewed{\ensuremath{>0.99}}}
\expandafter\def\csname GW251117_213833_MBTAPBBH\endcsname{\reviewed{\ensuremath{>0.99}}}
\newcommand{\MBTAPBBH}[1]{\csname #1_MBTAPBBH\endcsname}

\expandafter\def\csname GW250129_035022_MBTAPBNS\endcsname{\reviewed{\text{--}}}
\expandafter\def\csname GW250129_170803_MBTAPBNS\endcsname{\reviewed{\text{--}}}
\expandafter\def\csname GW250131_031041_MBTAPBNS\endcsname{\reviewed{\text{--}}}
\expandafter\def\csname GW250202_184902_MBTAPBNS\endcsname{\reviewed{\ensuremath{<0.01}}}
\expandafter\def\csname GW250204_052240_MBTAPBNS\endcsname{\reviewed{\ensuremath{<0.01}}}
\expandafter\def\csname GW250204_055259_MBTAPBNS\endcsname{\reviewed{\ensuremath{<0.01}}}
\expandafter\def\csname GW250205_103541_MBTAPBNS\endcsname{\reviewed{\ensuremath{<0.01}}}
\expandafter\def\csname GW250205_215215_MBTAPBNS\endcsname{\reviewed{\ensuremath{<0.01}}}
\expandafter\def\csname GW250206_212530_MBTAPBNS\endcsname{\reviewed{0.59}}
\expandafter\def\csname GW250207_115645_MBTAPBNS\endcsname{\reviewed{\ensuremath{<0.01}}}
\expandafter\def\csname GW250207_160944_MBTAPBNS\endcsname{\reviewed{\ensuremath{<0.01}}}
\expandafter\def\csname GW250208_035106_MBTAPBNS\endcsname{\reviewed{\ensuremath{<0.01}}}
\expandafter\def\csname GW250208_112702_MBTAPBNS\endcsname{\reviewed{\ensuremath{<0.01}}}
\expandafter\def\csname GW250209_211438_MBTAPBNS\endcsname{\reviewed{\ensuremath{<0.01}}}
\expandafter\def\csname GW250210_123213_MBTAPBNS\endcsname{\reviewed{\text{--}}}
\expandafter\def\csname GW250211_022546_MBTAPBNS\endcsname{\reviewed{\ensuremath{<0.01}}}
\expandafter\def\csname GW250211_043543_MBTAPBNS\endcsname{\reviewed{\ensuremath{<0.01}}}
\expandafter\def\csname GW250213_151127_MBTAPBNS\endcsname{\reviewed{\ensuremath{<0.01}}}
\expandafter\def\csname GW250226_224838_MBTAPBNS\endcsname{\reviewed{\ensuremath{<0.01}}}
\expandafter\def\csname GW250227_001245_MBTAPBNS\endcsname{\reviewed{\ensuremath{<0.01}}}
\expandafter\def\csname GW250228_013839_MBTAPBNS\endcsname{\reviewed{\text{--}}}
\expandafter\def\csname GW250304_014131_MBTAPBNS\endcsname{\reviewed{\ensuremath{<0.01}}}
\expandafter\def\csname GW250304_062245_MBTAPBNS\endcsname{\reviewed{\ensuremath{<0.01}}}
\expandafter\def\csname GW250313_022623_MBTAPBNS\endcsname{\reviewed{\text{--}}}
\expandafter\def\csname GW250315_015805_MBTAPBNS\endcsname{\reviewed{\text{--}}}
\expandafter\def\csname GW250319_062536_MBTAPBNS\endcsname{\reviewed{\ensuremath{<0.01}}}
\expandafter\def\csname GW250319_125814_MBTAPBNS\endcsname{\reviewed{\ensuremath{<0.01}}}
\expandafter\def\csname GW250321_024326_MBTAPBNS\endcsname{\reviewed{\ensuremath{<0.01}}}
\expandafter\def\csname GW250326_015406_MBTAPBNS\endcsname{\reviewed{\ensuremath{<0.01}}}
\expandafter\def\csname GW250327_015331_MBTAPBNS\endcsname{\reviewed{\ensuremath{<0.01}}}
\expandafter\def\csname GW250328_054027_MBTAPBNS\endcsname{\reviewed{\ensuremath{<0.01}}}
\expandafter\def\csname GW250331_013448_MBTAPBNS\endcsname{\reviewed{\ensuremath{<0.01}}}
\expandafter\def\csname GW250619_203353_MBTAPBNS\endcsname{\reviewed{\text{--}}}
\expandafter\def\csname GW250628_182319_MBTAPBNS\endcsname{\reviewed{\ensuremath{<0.01}}}
\expandafter\def\csname GW250629_055036_MBTAPBNS\endcsname{\reviewed{\ensuremath{<0.01}}}
\expandafter\def\csname GW250629_121304_MBTAPBNS\endcsname{\reviewed{\ensuremath{<0.01}}}
\expandafter\def\csname GW250701_203440_MBTAPBNS\endcsname{\reviewed{\ensuremath{<0.01}}}
\expandafter\def\csname GW250701_231746_MBTAPBNS\endcsname{\reviewed{\ensuremath{<0.01}}}
\expandafter\def\csname GW250702_133200_MBTAPBNS\endcsname{\reviewed{\ensuremath{<0.01}}}
\expandafter\def\csname GW250704_043048_MBTAPBNS\endcsname{\reviewed{\ensuremath{<0.01}}}
\expandafter\def\csname GW250704_132820_MBTAPBNS\endcsname{\reviewed{\ensuremath{<0.01}}}
\expandafter\def\csname GW250705_162956_MBTAPBNS\endcsname{\reviewed{\ensuremath{<0.01}}}
\expandafter\def\csname GW250711_032725_MBTAPBNS\endcsname{\reviewed{\ensuremath{<0.01}}}
\expandafter\def\csname GW250711_064646_MBTAPBNS\endcsname{\reviewed{\text{--}}}
\expandafter\def\csname GW250712_142532_MBTAPBNS\endcsname{\reviewed{\ensuremath{<0.01}}}
\expandafter\def\csname GW250717_090104_MBTAPBNS\endcsname{\reviewed{\ensuremath{<0.01}}}
\expandafter\def\csname GW250725_040944_MBTAPBNS\endcsname{\reviewed{\ensuremath{<0.01}}}
\expandafter\def\csname GW250725_042050_MBTAPBNS\endcsname{\reviewed{\ensuremath{<0.01}}}
\expandafter\def\csname GW250726_082815_MBTAPBNS\endcsname{\reviewed{\ensuremath{<0.01}}}
\expandafter\def\csname GW250727_180329_MBTAPBNS\endcsname{\reviewed{\ensuremath{<0.01}}}
\expandafter\def\csname GW250727_200148_MBTAPBNS\endcsname{\reviewed{\ensuremath{<0.01}}}
\expandafter\def\csname GW250727_220426_MBTAPBNS\endcsname{\reviewed{\ensuremath{<0.01}}}
\expandafter\def\csname GW250802_202512_MBTAPBNS\endcsname{\reviewed{\ensuremath{<0.01}}}
\expandafter\def\csname GW250802_223937_MBTAPBNS\endcsname{\reviewed{\ensuremath{<0.01}}}
\expandafter\def\csname GW250804_005531_MBTAPBNS\endcsname{\reviewed{\text{--}}}
\expandafter\def\csname GW250805_134908_MBTAPBNS\endcsname{\reviewed{\ensuremath{<0.01}}}
\expandafter\def\csname GW250806_074831_MBTAPBNS\endcsname{\reviewed{\text{--}}}
\expandafter\def\csname GW250810_024336_MBTAPBNS\endcsname{\reviewed{\ensuremath{<0.01}}}
\expandafter\def\csname GW250810_091103_MBTAPBNS\endcsname{\reviewed{\text{--}}}
\expandafter\def\csname GW250810_142357_MBTAPBNS\endcsname{\reviewed{\ensuremath{<0.01}}}
\expandafter\def\csname GW250813_021200_MBTAPBNS\endcsname{\reviewed{\ensuremath{<0.01}}}
\expandafter\def\csname GW250815_155141_MBTAPBNS\endcsname{\reviewed{\text{--}}}
\expandafter\def\csname GW250816_090243_MBTAPBNS\endcsname{\reviewed{\text{--}}}
\expandafter\def\csname GW250818_020858_MBTAPBNS\endcsname{\reviewed{\ensuremath{<0.01}}}
\expandafter\def\csname GW250827_012757_MBTAPBNS\endcsname{\reviewed{\ensuremath{<0.01}}}
\expandafter\def\csname GW250827_224940_MBTAPBNS\endcsname{\reviewed{\ensuremath{<0.01}}}
\expandafter\def\csname GW250830_032709_MBTAPBNS\endcsname{\reviewed{\ensuremath{<0.01}}}
\expandafter\def\csname GW250830_102418_MBTAPBNS\endcsname{\reviewed{\ensuremath{<0.01}}}
\expandafter\def\csname GW250901_185941_MBTAPBNS\endcsname{\reviewed{\ensuremath{<0.01}}}
\expandafter\def\csname GW250903_191818_MBTAPBNS\endcsname{\reviewed{\ensuremath{<0.01}}}
\expandafter\def\csname GW250904_033307_MBTAPBNS\endcsname{\reviewed{\ensuremath{<0.01}}}
\expandafter\def\csname GW250904_102208_MBTAPBNS\endcsname{\reviewed{\ensuremath{<0.01}}}
\expandafter\def\csname GW250904_134952_MBTAPBNS\endcsname{\reviewed{\ensuremath{<0.01}}}
\expandafter\def\csname GW250906_122359_MBTAPBNS\endcsname{\reviewed{\ensuremath{<0.01}}}
\expandafter\def\csname GW250908_143428_MBTAPBNS\endcsname{\reviewed{\ensuremath{<0.01}}}
\expandafter\def\csname GW250911_074639_MBTAPBNS\endcsname{\reviewed{\ensuremath{<0.01}}}
\expandafter\def\csname GW250912_064008_MBTAPBNS\endcsname{\reviewed{\ensuremath{<0.01}}}
\expandafter\def\csname GW250912_200417_MBTAPBNS\endcsname{\reviewed{\text{--}}}
\expandafter\def\csname GW250917_132154_MBTAPBNS\endcsname{\reviewed{\ensuremath{<0.01}}}
\expandafter\def\csname GW250926_021111_MBTAPBNS\endcsname{\reviewed{\ensuremath{<0.01}}}
\expandafter\def\csname GW250927_152448_MBTAPBNS\endcsname{\reviewed{\text{--}}}
\expandafter\def\csname GW250927_173041_MBTAPBNS\endcsname{\reviewed{\ensuremath{<0.01}}}
\expandafter\def\csname GW250929_002732_MBTAPBNS\endcsname{\reviewed{\ensuremath{<0.01}}}
\expandafter\def\csname GW250929_024108_MBTAPBNS\endcsname{\reviewed{\ensuremath{<0.01}}}
\expandafter\def\csname GW251006_233717_MBTAPBNS\endcsname{\reviewed{\ensuremath{<0.01}}}
\expandafter\def\csname GW251007_073016_MBTAPBNS\endcsname{\reviewed{\ensuremath{<0.01}}}
\expandafter\def\csname GW251013_024414_MBTAPBNS\endcsname{\reviewed{\ensuremath{<0.01}}}
\expandafter\def\csname GW251014_113323_MBTAPBNS\endcsname{\reviewed{\ensuremath{<0.01}}}
\expandafter\def\csname GW251016_125505_MBTAPBNS\endcsname{\reviewed{\text{--}}}
\expandafter\def\csname GW251018_152547_MBTAPBNS\endcsname{\reviewed{\ensuremath{<0.01}}}
\expandafter\def\csname GW251021_032215_MBTAPBNS\endcsname{\reviewed{\ensuremath{<0.01}}}
\expandafter\def\csname GW251026_211605_MBTAPBNS\endcsname{\reviewed{\ensuremath{<0.01}}}
\expandafter\def\csname GW251031_185915_MBTAPBNS\endcsname{\reviewed{\ensuremath{<0.01}}}
\expandafter\def\csname GW251103_220526_MBTAPBNS\endcsname{\reviewed{\ensuremath{<0.01}}}
\expandafter\def\csname GW251105_125919_MBTAPBNS\endcsname{\reviewed{\ensuremath{<0.01}}}
\expandafter\def\csname GW251108_103243_MBTAPBNS\endcsname{\reviewed{\ensuremath{<0.01}}}
\expandafter\def\csname GW251108_173726_MBTAPBNS\endcsname{\reviewed{\text{--}}}
\expandafter\def\csname GW251108_191328_MBTAPBNS\endcsname{\reviewed{\ensuremath{<0.01}}}
\expandafter\def\csname GW251110_054357_MBTAPBNS\endcsname{\reviewed{\ensuremath{<0.01}}}
\expandafter\def\csname GW251116_232221_MBTAPBNS\endcsname{\reviewed{\ensuremath{<0.01}}}
\expandafter\def\csname GW251117_213833_MBTAPBNS\endcsname{\reviewed{\ensuremath{<0.01}}}
\newcommand{\MBTAPBNS}[1]{\csname #1_MBTAPBNS\endcsname}

\expandafter\def\csname GW250129_035022_MBTAPNSBH\endcsname{\reviewed{\text{--}}}
\expandafter\def\csname GW250129_170803_MBTAPNSBH\endcsname{\reviewed{\text{--}}}
\expandafter\def\csname GW250131_031041_MBTAPNSBH\endcsname{\reviewed{\text{--}}}
\expandafter\def\csname GW250202_184902_MBTAPNSBH\endcsname{\reviewed{\ensuremath{<0.01}}}
\expandafter\def\csname GW250204_052240_MBTAPNSBH\endcsname{\reviewed{\ensuremath{<0.01}}}
\expandafter\def\csname GW250204_055259_MBTAPNSBH\endcsname{\reviewed{\ensuremath{<0.01}}}
\expandafter\def\csname GW250205_103541_MBTAPNSBH\endcsname{\reviewed{\ensuremath{<0.01}}}
\expandafter\def\csname GW250205_215215_MBTAPNSBH\endcsname{\reviewed{\ensuremath{<0.01}}}
\expandafter\def\csname GW250206_212530_MBTAPNSBH\endcsname{\reviewed{0.16}}
\expandafter\def\csname GW250207_115645_MBTAPNSBH\endcsname{\reviewed{\ensuremath{<0.01}}}
\expandafter\def\csname GW250207_160944_MBTAPNSBH\endcsname{\reviewed{\ensuremath{<0.01}}}
\expandafter\def\csname GW250208_035106_MBTAPNSBH\endcsname{\reviewed{\ensuremath{<0.01}}}
\expandafter\def\csname GW250208_112702_MBTAPNSBH\endcsname{\reviewed{\ensuremath{<0.01}}}
\expandafter\def\csname GW250209_211438_MBTAPNSBH\endcsname{\reviewed{\ensuremath{<0.01}}}
\expandafter\def\csname GW250210_123213_MBTAPNSBH\endcsname{\reviewed{\text{--}}}
\expandafter\def\csname GW250211_022546_MBTAPNSBH\endcsname{\reviewed{\ensuremath{<0.01}}}
\expandafter\def\csname GW250211_043543_MBTAPNSBH\endcsname{\reviewed{\ensuremath{<0.01}}}
\expandafter\def\csname GW250213_151127_MBTAPNSBH\endcsname{\reviewed{\ensuremath{<0.01}}}
\expandafter\def\csname GW250226_224838_MBTAPNSBH\endcsname{\reviewed{\ensuremath{<0.01}}}
\expandafter\def\csname GW250227_001245_MBTAPNSBH\endcsname{\reviewed{\ensuremath{<0.01}}}
\expandafter\def\csname GW250228_013839_MBTAPNSBH\endcsname{\reviewed{\text{--}}}
\expandafter\def\csname GW250304_014131_MBTAPNSBH\endcsname{\reviewed{\ensuremath{<0.01}}}
\expandafter\def\csname GW250304_062245_MBTAPNSBH\endcsname{\reviewed{\ensuremath{<0.01}}}
\expandafter\def\csname GW250313_022623_MBTAPNSBH\endcsname{\reviewed{\text{--}}}
\expandafter\def\csname GW250315_015805_MBTAPNSBH\endcsname{\reviewed{\text{--}}}
\expandafter\def\csname GW250319_062536_MBTAPNSBH\endcsname{\reviewed{\ensuremath{<0.01}}}
\expandafter\def\csname GW250319_125814_MBTAPNSBH\endcsname{\reviewed{\ensuremath{<0.01}}}
\expandafter\def\csname GW250321_024326_MBTAPNSBH\endcsname{\reviewed{\ensuremath{<0.01}}}
\expandafter\def\csname GW250326_015406_MBTAPNSBH\endcsname{\reviewed{\ensuremath{<0.01}}}
\expandafter\def\csname GW250327_015331_MBTAPNSBH\endcsname{\reviewed{\ensuremath{<0.01}}}
\expandafter\def\csname GW250328_054027_MBTAPNSBH\endcsname{\reviewed{\ensuremath{<0.01}}}
\expandafter\def\csname GW250331_013448_MBTAPNSBH\endcsname{\reviewed{\ensuremath{<0.01}}}
\expandafter\def\csname GW250619_203353_MBTAPNSBH\endcsname{\reviewed{\text{--}}}
\expandafter\def\csname GW250628_182319_MBTAPNSBH\endcsname{\reviewed{\ensuremath{<0.01}}}
\expandafter\def\csname GW250629_055036_MBTAPNSBH\endcsname{\reviewed{\ensuremath{<0.01}}}
\expandafter\def\csname GW250629_121304_MBTAPNSBH\endcsname{\reviewed{\ensuremath{<0.01}}}
\expandafter\def\csname GW250701_203440_MBTAPNSBH\endcsname{\reviewed{\ensuremath{<0.01}}}
\expandafter\def\csname GW250701_231746_MBTAPNSBH\endcsname{\reviewed{\ensuremath{<0.01}}}
\expandafter\def\csname GW250702_133200_MBTAPNSBH\endcsname{\reviewed{\ensuremath{<0.01}}}
\expandafter\def\csname GW250704_043048_MBTAPNSBH\endcsname{\reviewed{\ensuremath{<0.01}}}
\expandafter\def\csname GW250704_132820_MBTAPNSBH\endcsname{\reviewed{\ensuremath{<0.01}}}
\expandafter\def\csname GW250705_162956_MBTAPNSBH\endcsname{\reviewed{\ensuremath{<0.01}}}
\expandafter\def\csname GW250711_032725_MBTAPNSBH\endcsname{\reviewed{\ensuremath{<0.01}}}
\expandafter\def\csname GW250711_064646_MBTAPNSBH\endcsname{\reviewed{\text{--}}}
\expandafter\def\csname GW250712_142532_MBTAPNSBH\endcsname{\reviewed{\ensuremath{<0.01}}}
\expandafter\def\csname GW250717_090104_MBTAPNSBH\endcsname{\reviewed{\ensuremath{<0.01}}}
\expandafter\def\csname GW250725_040944_MBTAPNSBH\endcsname{\reviewed{\ensuremath{<0.01}}}
\expandafter\def\csname GW250725_042050_MBTAPNSBH\endcsname{\reviewed{\ensuremath{<0.01}}}
\expandafter\def\csname GW250726_082815_MBTAPNSBH\endcsname{\reviewed{\ensuremath{<0.01}}}
\expandafter\def\csname GW250727_180329_MBTAPNSBH\endcsname{\reviewed{\ensuremath{<0.01}}}
\expandafter\def\csname GW250727_200148_MBTAPNSBH\endcsname{\reviewed{\ensuremath{<0.01}}}
\expandafter\def\csname GW250727_220426_MBTAPNSBH\endcsname{\reviewed{\ensuremath{<0.01}}}
\expandafter\def\csname GW250802_202512_MBTAPNSBH\endcsname{\reviewed{\ensuremath{<0.01}}}
\expandafter\def\csname GW250802_223937_MBTAPNSBH\endcsname{\reviewed{\ensuremath{<0.01}}}
\expandafter\def\csname GW250804_005531_MBTAPNSBH\endcsname{\reviewed{\text{--}}}
\expandafter\def\csname GW250805_134908_MBTAPNSBH\endcsname{\reviewed{\ensuremath{<0.01}}}
\expandafter\def\csname GW250806_074831_MBTAPNSBH\endcsname{\reviewed{\text{--}}}
\expandafter\def\csname GW250810_024336_MBTAPNSBH\endcsname{\reviewed{\ensuremath{<0.01}}}
\expandafter\def\csname GW250810_091103_MBTAPNSBH\endcsname{\reviewed{\text{--}}}
\expandafter\def\csname GW250810_142357_MBTAPNSBH\endcsname{\reviewed{\ensuremath{<0.01}}}
\expandafter\def\csname GW250813_021200_MBTAPNSBH\endcsname{\reviewed{\ensuremath{<0.01}}}
\expandafter\def\csname GW250815_155141_MBTAPNSBH\endcsname{\reviewed{\text{--}}}
\expandafter\def\csname GW250816_090243_MBTAPNSBH\endcsname{\reviewed{\text{--}}}
\expandafter\def\csname GW250818_020858_MBTAPNSBH\endcsname{\reviewed{\ensuremath{<0.01}}}
\expandafter\def\csname GW250827_012757_MBTAPNSBH\endcsname{\reviewed{\ensuremath{<0.01}}}
\expandafter\def\csname GW250827_224940_MBTAPNSBH\endcsname{\reviewed{\ensuremath{<0.01}}}
\expandafter\def\csname GW250830_032709_MBTAPNSBH\endcsname{\reviewed{\ensuremath{<0.01}}}
\expandafter\def\csname GW250830_102418_MBTAPNSBH\endcsname{\reviewed{\ensuremath{<0.01}}}
\expandafter\def\csname GW250901_185941_MBTAPNSBH\endcsname{\reviewed{\ensuremath{<0.01}}}
\expandafter\def\csname GW250903_191818_MBTAPNSBH\endcsname{\reviewed{\ensuremath{<0.01}}}
\expandafter\def\csname GW250904_033307_MBTAPNSBH\endcsname{\reviewed{\ensuremath{<0.01}}}
\expandafter\def\csname GW250904_102208_MBTAPNSBH\endcsname{\reviewed{\ensuremath{<0.01}}}
\expandafter\def\csname GW250904_134952_MBTAPNSBH\endcsname{\reviewed{\ensuremath{<0.01}}}
\expandafter\def\csname GW250906_122359_MBTAPNSBH\endcsname{\reviewed{\ensuremath{<0.01}}}
\expandafter\def\csname GW250908_143428_MBTAPNSBH\endcsname{\reviewed{\ensuremath{<0.01}}}
\expandafter\def\csname GW250911_074639_MBTAPNSBH\endcsname{\reviewed{\ensuremath{<0.01}}}
\expandafter\def\csname GW250912_064008_MBTAPNSBH\endcsname{\reviewed{\ensuremath{<0.01}}}
\expandafter\def\csname GW250912_200417_MBTAPNSBH\endcsname{\reviewed{\text{--}}}
\expandafter\def\csname GW250917_132154_MBTAPNSBH\endcsname{\reviewed{\ensuremath{<0.01}}}
\expandafter\def\csname GW250926_021111_MBTAPNSBH\endcsname{\reviewed{\ensuremath{<0.01}}}
\expandafter\def\csname GW250927_152448_MBTAPNSBH\endcsname{\reviewed{\text{--}}}
\expandafter\def\csname GW250927_173041_MBTAPNSBH\endcsname{\reviewed{\ensuremath{<0.01}}}
\expandafter\def\csname GW250929_002732_MBTAPNSBH\endcsname{\reviewed{\ensuremath{<0.01}}}
\expandafter\def\csname GW250929_024108_MBTAPNSBH\endcsname{\reviewed{\ensuremath{<0.01}}}
\expandafter\def\csname GW251006_233717_MBTAPNSBH\endcsname{\reviewed{\ensuremath{<0.01}}}
\expandafter\def\csname GW251007_073016_MBTAPNSBH\endcsname{\reviewed{\ensuremath{<0.01}}}
\expandafter\def\csname GW251013_024414_MBTAPNSBH\endcsname{\reviewed{\ensuremath{<0.01}}}
\expandafter\def\csname GW251014_113323_MBTAPNSBH\endcsname{\reviewed{\ensuremath{<0.01}}}
\expandafter\def\csname GW251016_125505_MBTAPNSBH\endcsname{\reviewed{\text{--}}}
\expandafter\def\csname GW251018_152547_MBTAPNSBH\endcsname{\reviewed{\ensuremath{<0.01}}}
\expandafter\def\csname GW251021_032215_MBTAPNSBH\endcsname{\reviewed{\ensuremath{<0.01}}}
\expandafter\def\csname GW251026_211605_MBTAPNSBH\endcsname{\reviewed{\ensuremath{<0.01}}}
\expandafter\def\csname GW251031_185915_MBTAPNSBH\endcsname{\reviewed{\ensuremath{<0.01}}}
\expandafter\def\csname GW251103_220526_MBTAPNSBH\endcsname{\reviewed{\ensuremath{<0.01}}}
\expandafter\def\csname GW251105_125919_MBTAPNSBH\endcsname{\reviewed{\ensuremath{<0.01}}}
\expandafter\def\csname GW251108_103243_MBTAPNSBH\endcsname{\reviewed{\ensuremath{<0.01}}}
\expandafter\def\csname GW251108_173726_MBTAPNSBH\endcsname{\reviewed{\text{--}}}
\expandafter\def\csname GW251108_191328_MBTAPNSBH\endcsname{\reviewed{\ensuremath{<0.01}}}
\expandafter\def\csname GW251110_054357_MBTAPNSBH\endcsname{\reviewed{\ensuremath{<0.01}}}
\expandafter\def\csname GW251116_232221_MBTAPNSBH\endcsname{\reviewed{\ensuremath{<0.01}}}
\expandafter\def\csname GW251117_213833_MBTAPNSBH\endcsname{\reviewed{\ensuremath{<0.01}}}
\newcommand{\MBTAPNSBH}[1]{\csname #1_MBTAPNSBH\endcsname}

\expandafter\def\csname GW250129_035022_PYCBCPTERRES\endcsname{\reviewed{\text{--}}}
\expandafter\def\csname GW250129_170803_PYCBCPTERRES\endcsname{\reviewed{\text{--}}}
\expandafter\def\csname GW250131_031041_PYCBCPTERRES\endcsname{\reviewed{0.4382485894742495}}
\expandafter\def\csname GW250202_184902_PYCBCPTERRES\endcsname{\reviewed{0.05911496496219882}}
\expandafter\def\csname GW250204_052240_PYCBCPTERRES\endcsname{\reviewed{0.4382485894742495}}
\expandafter\def\csname GW250204_055259_PYCBCPTERRES\endcsname{\reviewed{1.956890816425757e-07}}
\expandafter\def\csname GW250205_103541_PYCBCPTERRES\endcsname{\reviewed{3.477997926813214e-07}}
\expandafter\def\csname GW250205_215215_PYCBCPTERRES\endcsname{\reviewed{8.732512270502482e-05}}
\expandafter\def\csname GW250206_212530_PYCBCPTERRES\endcsname{\reviewed{\text{--}}}
\expandafter\def\csname GW250207_115645_PYCBCPTERRES\endcsname{\reviewed{2.25904240002415e-06}}
\expandafter\def\csname GW250207_160944_PYCBCPTERRES\endcsname{\reviewed{0.9107588595453016}}
\expandafter\def\csname GW250208_035106_PYCBCPTERRES\endcsname{\reviewed{\text{--}}}
\expandafter\def\csname GW250208_112702_PYCBCPTERRES\endcsname{\reviewed{\text{--}}}
\expandafter\def\csname GW250209_211438_PYCBCPTERRES\endcsname{\reviewed{0.4382485894742495}}
\expandafter\def\csname GW250210_123213_PYCBCPTERRES\endcsname{\reviewed{\text{--}}}
\expandafter\def\csname GW250211_022546_PYCBCPTERRES\endcsname{\reviewed{1.7369028279196536e-07}}
\expandafter\def\csname GW250211_043543_PYCBCPTERRES\endcsname{\reviewed{0.0007906365241321955}}
\expandafter\def\csname GW250213_151127_PYCBCPTERRES\endcsname{\reviewed{2.3135930860074624e-05}}
\expandafter\def\csname GW250226_224838_PYCBCPTERRES\endcsname{\reviewed{6.611628494390377e-05}}
\expandafter\def\csname GW250227_001245_PYCBCPTERRES\endcsname{\reviewed{0.0028940243509683605}}
\expandafter\def\csname GW250228_013839_PYCBCPTERRES\endcsname{\reviewed{0.8825030837655892}}
\expandafter\def\csname GW250304_014131_PYCBCPTERRES\endcsname{\reviewed{0.017514493601451214}}
\expandafter\def\csname GW250304_062245_PYCBCPTERRES\endcsname{\reviewed{0.024740598546846675}}
\expandafter\def\csname GW250313_022623_PYCBCPTERRES\endcsname{\reviewed{0.9137616709648229}}
\expandafter\def\csname GW250315_015805_PYCBCPTERRES\endcsname{\reviewed{\text{--}}}
\expandafter\def\csname GW250319_062536_PYCBCPTERRES\endcsname{\reviewed{\text{--}}}
\expandafter\def\csname GW250319_125814_PYCBCPTERRES\endcsname{\reviewed{0.45115348770789565}}
\expandafter\def\csname GW250321_024326_PYCBCPTERRES\endcsname{\reviewed{\text{--}}}
\expandafter\def\csname GW250326_015406_PYCBCPTERRES\endcsname{\reviewed{1.6348346857841447e-05}}
\expandafter\def\csname GW250327_015331_PYCBCPTERRES\endcsname{\reviewed{0.45115348770789565}}
\expandafter\def\csname GW250328_054027_PYCBCPTERRES\endcsname{\reviewed{1.514122843152527e-06}}
\expandafter\def\csname GW250331_013448_PYCBCPTERRES\endcsname{\reviewed{2.0545930078231216e-06}}
\expandafter\def\csname GW250619_203353_PYCBCPTERRES\endcsname{\reviewed{\text{--}}}
\expandafter\def\csname GW250628_182319_PYCBCPTERRES\endcsname{\reviewed{3.9265224480098554e-07}}
\expandafter\def\csname GW250629_055036_PYCBCPTERRES\endcsname{\reviewed{0.1476054868704867}}
\expandafter\def\csname GW250629_121304_PYCBCPTERRES\endcsname{\reviewed{0.00544966193761297}}
\expandafter\def\csname GW250701_203440_PYCBCPTERRES\endcsname{\reviewed{5.6867654582863e-08}}
\expandafter\def\csname GW250701_231746_PYCBCPTERRES\endcsname{\reviewed{5.6867654582863e-08}}
\expandafter\def\csname GW250702_133200_PYCBCPTERRES\endcsname{\reviewed{0.2513127439118292}}
\expandafter\def\csname GW250704_043048_PYCBCPTERRES\endcsname{\reviewed{5.535305047273315e-07}}
\expandafter\def\csname GW250704_132820_PYCBCPTERRES\endcsname{\reviewed{0.9253693588282559}}
\expandafter\def\csname GW250705_162956_PYCBCPTERRES\endcsname{\reviewed{7.065096304179395e-06}}
\expandafter\def\csname GW250711_032725_PYCBCPTERRES\endcsname{\reviewed{0.07957694911766577}}
\expandafter\def\csname GW250711_064646_PYCBCPTERRES\endcsname{\reviewed{\text{--}}}
\expandafter\def\csname GW250712_142532_PYCBCPTERRES\endcsname{\reviewed{0.000294349354076901}}
\expandafter\def\csname GW250717_090104_PYCBCPTERRES\endcsname{\reviewed{0.038886127947881446}}
\expandafter\def\csname GW250725_040944_PYCBCPTERRES\endcsname{\reviewed{0.00012454425668165922}}
\expandafter\def\csname GW250725_042050_PYCBCPTERRES\endcsname{\reviewed{0.000667577574288606}}
\expandafter\def\csname GW250726_082815_PYCBCPTERRES\endcsname{\reviewed{2.1777584563411613e-07}}
\expandafter\def\csname GW250727_180329_PYCBCPTERRES\endcsname{\reviewed{3.9559677723114585e-07}}
\expandafter\def\csname GW250727_200148_PYCBCPTERRES\endcsname{\reviewed{1.7130848043523836e-06}}
\expandafter\def\csname GW250727_220426_PYCBCPTERRES\endcsname{\reviewed{0.9359177604094876}}
\expandafter\def\csname GW250802_202512_PYCBCPTERRES\endcsname{\reviewed{0.23365362068944873}}
\expandafter\def\csname GW250802_223937_PYCBCPTERRES\endcsname{\reviewed{0.8506295789665128}}
\expandafter\def\csname GW250804_005531_PYCBCPTERRES\endcsname{\reviewed{0.45442825910752177}}
\expandafter\def\csname GW250805_134908_PYCBCPTERRES\endcsname{\reviewed{\text{--}}}
\expandafter\def\csname GW250806_074831_PYCBCPTERRES\endcsname{\reviewed{0.5961307171932742}}
\expandafter\def\csname GW250810_024336_PYCBCPTERRES\endcsname{\reviewed{0.9193515556126928}}
\expandafter\def\csname GW250810_091103_PYCBCPTERRES\endcsname{\reviewed{0.14803798553615152}}
\expandafter\def\csname GW250810_142357_PYCBCPTERRES\endcsname{\reviewed{6.741589352809297e-06}}
\expandafter\def\csname GW250813_021200_PYCBCPTERRES\endcsname{\reviewed{9.337057961647093e-07}}
\expandafter\def\csname GW250815_155141_PYCBCPTERRES\endcsname{\reviewed{\text{--}}}
\expandafter\def\csname GW250816_090243_PYCBCPTERRES\endcsname{\reviewed{0.32521124202624296}}
\expandafter\def\csname GW250818_020858_PYCBCPTERRES\endcsname{\reviewed{1.0241246903061567e-06}}
\expandafter\def\csname GW250827_012757_PYCBCPTERRES\endcsname{\reviewed{2.479884239641999e-07}}
\expandafter\def\csname GW250827_224940_PYCBCPTERRES\endcsname{\reviewed{1.5476674038477116e-07}}
\expandafter\def\csname GW250830_032709_PYCBCPTERRES\endcsname{\reviewed{3.217595592617418e-07}}
\expandafter\def\csname GW250830_102418_PYCBCPTERRES\endcsname{\reviewed{1.7300046973950805e-06}}
\expandafter\def\csname GW250901_185941_PYCBCPTERRES\endcsname{\reviewed{8.458184627055309e-06}}
\expandafter\def\csname GW250903_191818_PYCBCPTERRES\endcsname{\reviewed{0.16403467087681572}}
\expandafter\def\csname GW250904_033307_PYCBCPTERRES\endcsname{\reviewed{5.271950488331569e-07}}
\expandafter\def\csname GW250904_102208_PYCBCPTERRES\endcsname{\reviewed{6.763401264057549e-07}}
\expandafter\def\csname GW250904_134952_PYCBCPTERRES\endcsname{\reviewed{4.761243682321999e-07}}
\expandafter\def\csname GW250906_122359_PYCBCPTERRES\endcsname{\reviewed{8.447437685446209e-07}}
\expandafter\def\csname GW250908_143428_PYCBCPTERRES\endcsname{\reviewed{0.02597604637065004}}
\expandafter\def\csname GW250911_074639_PYCBCPTERRES\endcsname{\reviewed{7.245368994343638e-07}}
\expandafter\def\csname GW250912_064008_PYCBCPTERRES\endcsname{\reviewed{2.531524878441849e-06}}
\expandafter\def\csname GW250912_200417_PYCBCPTERRES\endcsname{\reviewed{0.9867391605975036}}
\expandafter\def\csname GW250917_132154_PYCBCPTERRES\endcsname{\reviewed{2.700208327822548e-06}}
\expandafter\def\csname GW250926_021111_PYCBCPTERRES\endcsname{\reviewed{0.7484005537320071}}
\expandafter\def\csname GW250927_152448_PYCBCPTERRES\endcsname{\reviewed{4.029039282264069e-05}}
\expandafter\def\csname GW250927_173041_PYCBCPTERRES\endcsname{\reviewed{0.01429060740350074}}
\expandafter\def\csname GW250929_002732_PYCBCPTERRES\endcsname{\reviewed{0.3512942897141998}}
\expandafter\def\csname GW250929_024108_PYCBCPTERRES\endcsname{\reviewed{0.7395852309823194}}
\expandafter\def\csname GW251006_233717_PYCBCPTERRES\endcsname{\reviewed{3.325533106030912e-07}}
\expandafter\def\csname GW251007_073016_PYCBCPTERRES\endcsname{\reviewed{\text{--}}}
\expandafter\def\csname GW251013_024414_PYCBCPTERRES\endcsname{\reviewed{7.814480717419635e-05}}
\expandafter\def\csname GW251014_113323_PYCBCPTERRES\endcsname{\reviewed{5.794564283653504e-07}}
\expandafter\def\csname GW251016_125505_PYCBCPTERRES\endcsname{\reviewed{\text{--}}}
\expandafter\def\csname GW251018_152547_PYCBCPTERRES\endcsname{\reviewed{6.01272207741143e-07}}
\expandafter\def\csname GW251021_032215_PYCBCPTERRES\endcsname{\reviewed{0.05235796050507412}}
\expandafter\def\csname GW251026_211605_PYCBCPTERRES\endcsname{\reviewed{4.713073590783887e-07}}
\expandafter\def\csname GW251031_185915_PYCBCPTERRES\endcsname{\reviewed{0.0002496632989604991}}
\expandafter\def\csname GW251103_220526_PYCBCPTERRES\endcsname{\reviewed{4.6655746202469044e-05}}
\expandafter\def\csname GW251105_125919_PYCBCPTERRES\endcsname{\reviewed{2.239442199447071e-07}}
\expandafter\def\csname GW251108_103243_PYCBCPTERRES\endcsname{\reviewed{4.50721638535182e-07}}
\expandafter\def\csname GW251108_173726_PYCBCPTERRES\endcsname{\reviewed{\text{--}}}
\expandafter\def\csname GW251108_191328_PYCBCPTERRES\endcsname{\reviewed{0.00014527403919355707}}
\expandafter\def\csname GW251110_054357_PYCBCPTERRES\endcsname{\reviewed{0.21401532035798154}}
\expandafter\def\csname GW251116_232221_PYCBCPTERRES\endcsname{\reviewed{3.7590543202109767e-07}}
\expandafter\def\csname GW251117_213833_PYCBCPTERRES\endcsname{\reviewed{1.9631929902363645e-07}}

\expandafter\def\csname GW250129_035022_PYCBCPASTRO\endcsname{\reviewed{\text{--}}}
\expandafter\def\csname GW250129_170803_PYCBCPASTRO\endcsname{\reviewed{\text{--}}}
\expandafter\def\csname GW250131_031041_PYCBCPASTRO\endcsname{\reviewed{0.56}}
\expandafter\def\csname GW250202_184902_PYCBCPASTRO\endcsname{\reviewed{0.94}}
\expandafter\def\csname GW250204_052240_PYCBCPASTRO\endcsname{\reviewed{0.56}}
\expandafter\def\csname GW250204_055259_PYCBCPASTRO\endcsname{\reviewed{\ensuremath{>0.99}}}
\expandafter\def\csname GW250205_103541_PYCBCPASTRO\endcsname{\reviewed{\ensuremath{>0.99}}}
\expandafter\def\csname GW250205_215215_PYCBCPASTRO\endcsname{\reviewed{\ensuremath{>0.99}}}
\expandafter\def\csname GW250206_212530_PYCBCPASTRO\endcsname{\reviewed{\text{--}}}
\expandafter\def\csname GW250207_115645_PYCBCPASTRO\endcsname{\reviewed{\ensuremath{>0.99}}}
\expandafter\def\csname GW250207_160944_PYCBCPASTRO\endcsname{\reviewed{0.09}}
\expandafter\def\csname GW250208_035106_PYCBCPASTRO\endcsname{\reviewed{\text{--}}}
\expandafter\def\csname GW250208_112702_PYCBCPASTRO\endcsname{\reviewed{\text{--}}}
\expandafter\def\csname GW250209_211438_PYCBCPASTRO\endcsname{\reviewed{0.56}}
\expandafter\def\csname GW250210_123213_PYCBCPASTRO\endcsname{\reviewed{\text{--}}}
\expandafter\def\csname GW250211_022546_PYCBCPASTRO\endcsname{\reviewed{\ensuremath{>0.99}}}
\expandafter\def\csname GW250211_043543_PYCBCPASTRO\endcsname{\reviewed{\ensuremath{>0.99}}}
\expandafter\def\csname GW250213_151127_PYCBCPASTRO\endcsname{\reviewed{\ensuremath{>0.99}}}
\expandafter\def\csname GW250226_224838_PYCBCPASTRO\endcsname{\reviewed{\ensuremath{>0.99}}}
\expandafter\def\csname GW250227_001245_PYCBCPASTRO\endcsname{\reviewed{\ensuremath{>0.99}}}
\expandafter\def\csname GW250228_013839_PYCBCPASTRO\endcsname{\reviewed{0.12}}
\expandafter\def\csname GW250304_014131_PYCBCPASTRO\endcsname{\reviewed{0.98}}
\expandafter\def\csname GW250304_062245_PYCBCPASTRO\endcsname{\reviewed{0.98}}
\expandafter\def\csname GW250313_022623_PYCBCPASTRO\endcsname{\reviewed{0.09}}
\expandafter\def\csname GW250315_015805_PYCBCPASTRO\endcsname{\reviewed{\text{--}}}
\expandafter\def\csname GW250319_062536_PYCBCPASTRO\endcsname{\reviewed{\text{--}}}
\expandafter\def\csname GW250319_125814_PYCBCPASTRO\endcsname{\reviewed{0.55}}
\expandafter\def\csname GW250321_024326_PYCBCPASTRO\endcsname{\reviewed{\text{--}}}
\expandafter\def\csname GW250326_015406_PYCBCPASTRO\endcsname{\reviewed{\ensuremath{>0.99}}}
\expandafter\def\csname GW250327_015331_PYCBCPASTRO\endcsname{\reviewed{0.55}}
\expandafter\def\csname GW250328_054027_PYCBCPASTRO\endcsname{\reviewed{\ensuremath{>0.99}}}
\expandafter\def\csname GW250331_013448_PYCBCPASTRO\endcsname{\reviewed{\ensuremath{>0.99}}}
\expandafter\def\csname GW250619_203353_PYCBCPASTRO\endcsname{\reviewed{\text{--}}}
\expandafter\def\csname GW250628_182319_PYCBCPASTRO\endcsname{\reviewed{\ensuremath{>0.99}}}
\expandafter\def\csname GW250629_055036_PYCBCPASTRO\endcsname{\reviewed{0.85}}
\expandafter\def\csname GW250629_121304_PYCBCPASTRO\endcsname{\reviewed{\ensuremath{>0.99}}}
\expandafter\def\csname GW250701_203440_PYCBCPASTRO\endcsname{\reviewed{\ensuremath{>0.99}}}
\expandafter\def\csname GW250701_231746_PYCBCPASTRO\endcsname{\reviewed{\ensuremath{>0.99}}}
\expandafter\def\csname GW250702_133200_PYCBCPASTRO\endcsname{\reviewed{0.75}}
\expandafter\def\csname GW250704_043048_PYCBCPASTRO\endcsname{\reviewed{\ensuremath{>0.99}}}
\expandafter\def\csname GW250704_132820_PYCBCPASTRO\endcsname{\reviewed{0.07}}
\expandafter\def\csname GW250705_162956_PYCBCPASTRO\endcsname{\reviewed{\ensuremath{>0.99}}}
\expandafter\def\csname GW250711_032725_PYCBCPASTRO\endcsname{\reviewed{0.92}}
\expandafter\def\csname GW250711_064646_PYCBCPASTRO\endcsname{\reviewed{\text{--}}}
\expandafter\def\csname GW250712_142532_PYCBCPASTRO\endcsname{\reviewed{\ensuremath{>0.99}}}
\expandafter\def\csname GW250717_090104_PYCBCPASTRO\endcsname{\reviewed{0.96}}
\expandafter\def\csname GW250725_040944_PYCBCPASTRO\endcsname{\reviewed{\ensuremath{>0.99}}}
\expandafter\def\csname GW250725_042050_PYCBCPASTRO\endcsname{\reviewed{\ensuremath{>0.99}}}
\expandafter\def\csname GW250726_082815_PYCBCPASTRO\endcsname{\reviewed{\ensuremath{>0.99}}}
\expandafter\def\csname GW250727_180329_PYCBCPASTRO\endcsname{\reviewed{\ensuremath{>0.99}}}
\expandafter\def\csname GW250727_200148_PYCBCPASTRO\endcsname{\reviewed{\ensuremath{>0.99}}}
\expandafter\def\csname GW250727_220426_PYCBCPASTRO\endcsname{\reviewed{0.06}}
\expandafter\def\csname GW250802_202512_PYCBCPASTRO\endcsname{\reviewed{0.77}}
\expandafter\def\csname GW250802_223937_PYCBCPASTRO\endcsname{\reviewed{0.15}}
\expandafter\def\csname GW250804_005531_PYCBCPASTRO\endcsname{\reviewed{0.55}}
\expandafter\def\csname GW250805_134908_PYCBCPASTRO\endcsname{\reviewed{\text{--}}}
\expandafter\def\csname GW250806_074831_PYCBCPASTRO\endcsname{\reviewed{0.40}}
\expandafter\def\csname GW250810_024336_PYCBCPASTRO\endcsname{\reviewed{0.08}}
\expandafter\def\csname GW250810_091103_PYCBCPASTRO\endcsname{\reviewed{0.85}}
\expandafter\def\csname GW250810_142357_PYCBCPASTRO\endcsname{\reviewed{\ensuremath{>0.99}}}
\expandafter\def\csname GW250813_021200_PYCBCPASTRO\endcsname{\reviewed{\ensuremath{>0.99}}}
\expandafter\def\csname GW250815_155141_PYCBCPASTRO\endcsname{\reviewed{\text{--}}}
\expandafter\def\csname GW250816_090243_PYCBCPASTRO\endcsname{\reviewed{0.67}}
\expandafter\def\csname GW250818_020858_PYCBCPASTRO\endcsname{\reviewed{\ensuremath{>0.99}}}
\expandafter\def\csname GW250827_012757_PYCBCPASTRO\endcsname{\reviewed{\ensuremath{>0.99}}}
\expandafter\def\csname GW250827_224940_PYCBCPASTRO\endcsname{\reviewed{\ensuremath{>0.99}}}
\expandafter\def\csname GW250830_032709_PYCBCPASTRO\endcsname{\reviewed{\ensuremath{>0.99}}}
\expandafter\def\csname GW250830_102418_PYCBCPASTRO\endcsname{\reviewed{\ensuremath{>0.99}}}
\expandafter\def\csname GW250901_185941_PYCBCPASTRO\endcsname{\reviewed{\ensuremath{>0.99}}}
\expandafter\def\csname GW250903_191818_PYCBCPASTRO\endcsname{\reviewed{0.84}}
\expandafter\def\csname GW250904_033307_PYCBCPASTRO\endcsname{\reviewed{\ensuremath{>0.99}}}
\expandafter\def\csname GW250904_102208_PYCBCPASTRO\endcsname{\reviewed{\ensuremath{>0.99}}}
\expandafter\def\csname GW250904_134952_PYCBCPASTRO\endcsname{\reviewed{\ensuremath{>0.99}}}
\expandafter\def\csname GW250906_122359_PYCBCPASTRO\endcsname{\reviewed{\ensuremath{>0.99}}}
\expandafter\def\csname GW250908_143428_PYCBCPASTRO\endcsname{\reviewed{0.97}}
\expandafter\def\csname GW250911_074639_PYCBCPASTRO\endcsname{\reviewed{\ensuremath{>0.99}}}
\expandafter\def\csname GW250912_064008_PYCBCPASTRO\endcsname{\reviewed{\ensuremath{>0.99}}}
\expandafter\def\csname GW250912_200417_PYCBCPASTRO\endcsname{\reviewed{0.01}}
\expandafter\def\csname GW250917_132154_PYCBCPASTRO\endcsname{\reviewed{\ensuremath{>0.99}}}
\expandafter\def\csname GW250926_021111_PYCBCPASTRO\endcsname{\reviewed{0.25}}
\expandafter\def\csname GW250927_152448_PYCBCPASTRO\endcsname{\reviewed{\ensuremath{>0.99}}}
\expandafter\def\csname GW250927_173041_PYCBCPASTRO\endcsname{\reviewed{0.99}}
\expandafter\def\csname GW250929_002732_PYCBCPASTRO\endcsname{\reviewed{0.65}}
\expandafter\def\csname GW250929_024108_PYCBCPASTRO\endcsname{\reviewed{0.26}}
\expandafter\def\csname GW251006_233717_PYCBCPASTRO\endcsname{\reviewed{\ensuremath{>0.99}}}
\expandafter\def\csname GW251007_073016_PYCBCPASTRO\endcsname{\reviewed{\text{--}}}
\expandafter\def\csname GW251013_024414_PYCBCPASTRO\endcsname{\reviewed{\ensuremath{>0.99}}}
\expandafter\def\csname GW251014_113323_PYCBCPASTRO\endcsname{\reviewed{\ensuremath{>0.99}}}
\expandafter\def\csname GW251016_125505_PYCBCPASTRO\endcsname{\reviewed{\text{--}}}
\expandafter\def\csname GW251018_152547_PYCBCPASTRO\endcsname{\reviewed{\ensuremath{>0.99}}}
\expandafter\def\csname GW251021_032215_PYCBCPASTRO\endcsname{\reviewed{0.95}}
\expandafter\def\csname GW251026_211605_PYCBCPASTRO\endcsname{\reviewed{\ensuremath{>0.99}}}
\expandafter\def\csname GW251031_185915_PYCBCPASTRO\endcsname{\reviewed{\ensuremath{>0.99}}}
\expandafter\def\csname GW251103_220526_PYCBCPASTRO\endcsname{\reviewed{\ensuremath{>0.99}}}
\expandafter\def\csname GW251105_125919_PYCBCPASTRO\endcsname{\reviewed{\ensuremath{>0.99}}}
\expandafter\def\csname GW251108_103243_PYCBCPASTRO\endcsname{\reviewed{\ensuremath{>0.99}}}
\expandafter\def\csname GW251108_173726_PYCBCPASTRO\endcsname{\reviewed{\text{--}}}
\expandafter\def\csname GW251108_191328_PYCBCPASTRO\endcsname{\reviewed{\ensuremath{>0.99}}}
\expandafter\def\csname GW251110_054357_PYCBCPASTRO\endcsname{\reviewed{0.79}}
\expandafter\def\csname GW251116_232221_PYCBCPASTRO\endcsname{\reviewed{\ensuremath{>0.99}}}
\expandafter\def\csname GW251117_213833_PYCBCPASTRO\endcsname{\reviewed{\ensuremath{>0.99}}}
\newcommand{\PYCBCPASTRO}[1]{\csname #1_PYCBCPASTRO\endcsname}

\expandafter\def\csname GW250129_035022_PYCBCMEETSPASTROTHRESH\endcsname{\reviewed{}}
\expandafter\def\csname GW250129_170803_PYCBCMEETSPASTROTHRESH\endcsname{\reviewed{}}
\expandafter\def\csname GW250131_031041_PYCBCMEETSPASTROTHRESH\endcsname{\reviewed{}}
\expandafter\def\csname GW250202_184902_PYCBCMEETSPASTROTHRESH\endcsname{\reviewed{}}
\expandafter\def\csname GW250204_052240_PYCBCMEETSPASTROTHRESH\endcsname{\reviewed{}}
\expandafter\def\csname GW250204_055259_PYCBCMEETSPASTROTHRESH\endcsname{\reviewed{}}
\expandafter\def\csname GW250205_103541_PYCBCMEETSPASTROTHRESH\endcsname{\reviewed{}}
\expandafter\def\csname GW250205_215215_PYCBCMEETSPASTROTHRESH\endcsname{\reviewed{}}
\expandafter\def\csname GW250206_212530_PYCBCMEETSPASTROTHRESH\endcsname{\reviewed{}}
\expandafter\def\csname GW250207_115645_PYCBCMEETSPASTROTHRESH\endcsname{\reviewed{}}
\expandafter\def\csname GW250207_160944_PYCBCMEETSPASTROTHRESH\endcsname{\reviewed{\it }}
\expandafter\def\csname GW250208_035106_PYCBCMEETSPASTROTHRESH\endcsname{\reviewed{}}
\expandafter\def\csname GW250208_112702_PYCBCMEETSPASTROTHRESH\endcsname{\reviewed{}}
\expandafter\def\csname GW250209_211438_PYCBCMEETSPASTROTHRESH\endcsname{\reviewed{}}
\expandafter\def\csname GW250210_123213_PYCBCMEETSPASTROTHRESH\endcsname{\reviewed{}}
\expandafter\def\csname GW250211_022546_PYCBCMEETSPASTROTHRESH\endcsname{\reviewed{}}
\expandafter\def\csname GW250211_043543_PYCBCMEETSPASTROTHRESH\endcsname{\reviewed{}}
\expandafter\def\csname GW250213_151127_PYCBCMEETSPASTROTHRESH\endcsname{\reviewed{}}
\expandafter\def\csname GW250226_224838_PYCBCMEETSPASTROTHRESH\endcsname{\reviewed{}}
\expandafter\def\csname GW250227_001245_PYCBCMEETSPASTROTHRESH\endcsname{\reviewed{}}
\expandafter\def\csname GW250228_013839_PYCBCMEETSPASTROTHRESH\endcsname{\reviewed{\it }}
\expandafter\def\csname GW250304_014131_PYCBCMEETSPASTROTHRESH\endcsname{\reviewed{}}
\expandafter\def\csname GW250304_062245_PYCBCMEETSPASTROTHRESH\endcsname{\reviewed{}}
\expandafter\def\csname GW250313_022623_PYCBCMEETSPASTROTHRESH\endcsname{\reviewed{\it }}
\expandafter\def\csname GW250315_015805_PYCBCMEETSPASTROTHRESH\endcsname{\reviewed{}}
\expandafter\def\csname GW250319_062536_PYCBCMEETSPASTROTHRESH\endcsname{\reviewed{}}
\expandafter\def\csname GW250319_125814_PYCBCMEETSPASTROTHRESH\endcsname{\reviewed{}}
\expandafter\def\csname GW250321_024326_PYCBCMEETSPASTROTHRESH\endcsname{\reviewed{}}
\expandafter\def\csname GW250326_015406_PYCBCMEETSPASTROTHRESH\endcsname{\reviewed{}}
\expandafter\def\csname GW250327_015331_PYCBCMEETSPASTROTHRESH\endcsname{\reviewed{}}
\expandafter\def\csname GW250328_054027_PYCBCMEETSPASTROTHRESH\endcsname{\reviewed{}}
\expandafter\def\csname GW250331_013448_PYCBCMEETSPASTROTHRESH\endcsname{\reviewed{}}
\expandafter\def\csname GW250619_203353_PYCBCMEETSPASTROTHRESH\endcsname{\reviewed{}}
\expandafter\def\csname GW250628_182319_PYCBCMEETSPASTROTHRESH\endcsname{\reviewed{}}
\expandafter\def\csname GW250629_055036_PYCBCMEETSPASTROTHRESH\endcsname{\reviewed{}}
\expandafter\def\csname GW250629_121304_PYCBCMEETSPASTROTHRESH\endcsname{\reviewed{}}
\expandafter\def\csname GW250701_203440_PYCBCMEETSPASTROTHRESH\endcsname{\reviewed{}}
\expandafter\def\csname GW250701_231746_PYCBCMEETSPASTROTHRESH\endcsname{\reviewed{}}
\expandafter\def\csname GW250702_133200_PYCBCMEETSPASTROTHRESH\endcsname{\reviewed{}}
\expandafter\def\csname GW250704_043048_PYCBCMEETSPASTROTHRESH\endcsname{\reviewed{}}
\expandafter\def\csname GW250704_132820_PYCBCMEETSPASTROTHRESH\endcsname{\reviewed{\it }}
\expandafter\def\csname GW250705_162956_PYCBCMEETSPASTROTHRESH\endcsname{\reviewed{}}
\expandafter\def\csname GW250711_032725_PYCBCMEETSPASTROTHRESH\endcsname{\reviewed{}}
\expandafter\def\csname GW250711_064646_PYCBCMEETSPASTROTHRESH\endcsname{\reviewed{}}
\expandafter\def\csname GW250712_142532_PYCBCMEETSPASTROTHRESH\endcsname{\reviewed{}}
\expandafter\def\csname GW250717_090104_PYCBCMEETSPASTROTHRESH\endcsname{\reviewed{}}
\expandafter\def\csname GW250725_040944_PYCBCMEETSPASTROTHRESH\endcsname{\reviewed{}}
\expandafter\def\csname GW250725_042050_PYCBCMEETSPASTROTHRESH\endcsname{\reviewed{}}
\expandafter\def\csname GW250726_082815_PYCBCMEETSPASTROTHRESH\endcsname{\reviewed{}}
\expandafter\def\csname GW250727_180329_PYCBCMEETSPASTROTHRESH\endcsname{\reviewed{}}
\expandafter\def\csname GW250727_200148_PYCBCMEETSPASTROTHRESH\endcsname{\reviewed{}}
\expandafter\def\csname GW250727_220426_PYCBCMEETSPASTROTHRESH\endcsname{\reviewed{\it }}
\expandafter\def\csname GW250802_202512_PYCBCMEETSPASTROTHRESH\endcsname{\reviewed{}}
\expandafter\def\csname GW250802_223937_PYCBCMEETSPASTROTHRESH\endcsname{\reviewed{\it }}
\expandafter\def\csname GW250804_005531_PYCBCMEETSPASTROTHRESH\endcsname{\reviewed{}}
\expandafter\def\csname GW250805_134908_PYCBCMEETSPASTROTHRESH\endcsname{\reviewed{}}
\expandafter\def\csname GW250806_074831_PYCBCMEETSPASTROTHRESH\endcsname{\reviewed{\it }}
\expandafter\def\csname GW250810_024336_PYCBCMEETSPASTROTHRESH\endcsname{\reviewed{\it }}
\expandafter\def\csname GW250810_091103_PYCBCMEETSPASTROTHRESH\endcsname{\reviewed{}}
\expandafter\def\csname GW250810_142357_PYCBCMEETSPASTROTHRESH\endcsname{\reviewed{}}
\expandafter\def\csname GW250813_021200_PYCBCMEETSPASTROTHRESH\endcsname{\reviewed{}}
\expandafter\def\csname GW250815_155141_PYCBCMEETSPASTROTHRESH\endcsname{\reviewed{}}
\expandafter\def\csname GW250816_090243_PYCBCMEETSPASTROTHRESH\endcsname{\reviewed{}}
\expandafter\def\csname GW250818_020858_PYCBCMEETSPASTROTHRESH\endcsname{\reviewed{}}
\expandafter\def\csname GW250827_012757_PYCBCMEETSPASTROTHRESH\endcsname{\reviewed{}}
\expandafter\def\csname GW250827_224940_PYCBCMEETSPASTROTHRESH\endcsname{\reviewed{}}
\expandafter\def\csname GW250830_032709_PYCBCMEETSPASTROTHRESH\endcsname{\reviewed{}}
\expandafter\def\csname GW250830_102418_PYCBCMEETSPASTROTHRESH\endcsname{\reviewed{}}
\expandafter\def\csname GW250901_185941_PYCBCMEETSPASTROTHRESH\endcsname{\reviewed{}}
\expandafter\def\csname GW250903_191818_PYCBCMEETSPASTROTHRESH\endcsname{\reviewed{}}
\expandafter\def\csname GW250904_033307_PYCBCMEETSPASTROTHRESH\endcsname{\reviewed{}}
\expandafter\def\csname GW250904_102208_PYCBCMEETSPASTROTHRESH\endcsname{\reviewed{}}
\expandafter\def\csname GW250904_134952_PYCBCMEETSPASTROTHRESH\endcsname{\reviewed{}}
\expandafter\def\csname GW250906_122359_PYCBCMEETSPASTROTHRESH\endcsname{\reviewed{}}
\expandafter\def\csname GW250908_143428_PYCBCMEETSPASTROTHRESH\endcsname{\reviewed{}}
\expandafter\def\csname GW250911_074639_PYCBCMEETSPASTROTHRESH\endcsname{\reviewed{}}
\expandafter\def\csname GW250912_064008_PYCBCMEETSPASTROTHRESH\endcsname{\reviewed{}}
\expandafter\def\csname GW250912_200417_PYCBCMEETSPASTROTHRESH\endcsname{\reviewed{\it }}
\expandafter\def\csname GW250917_132154_PYCBCMEETSPASTROTHRESH\endcsname{\reviewed{}}
\expandafter\def\csname GW250926_021111_PYCBCMEETSPASTROTHRESH\endcsname{\reviewed{\it }}
\expandafter\def\csname GW250927_152448_PYCBCMEETSPASTROTHRESH\endcsname{\reviewed{}}
\expandafter\def\csname GW250927_173041_PYCBCMEETSPASTROTHRESH\endcsname{\reviewed{}}
\expandafter\def\csname GW250929_002732_PYCBCMEETSPASTROTHRESH\endcsname{\reviewed{}}
\expandafter\def\csname GW250929_024108_PYCBCMEETSPASTROTHRESH\endcsname{\reviewed{\it }}
\expandafter\def\csname GW251006_233717_PYCBCMEETSPASTROTHRESH\endcsname{\reviewed{}}
\expandafter\def\csname GW251007_073016_PYCBCMEETSPASTROTHRESH\endcsname{\reviewed{}}
\expandafter\def\csname GW251013_024414_PYCBCMEETSPASTROTHRESH\endcsname{\reviewed{}}
\expandafter\def\csname GW251014_113323_PYCBCMEETSPASTROTHRESH\endcsname{\reviewed{}}
\expandafter\def\csname GW251016_125505_PYCBCMEETSPASTROTHRESH\endcsname{\reviewed{}}
\expandafter\def\csname GW251018_152547_PYCBCMEETSPASTROTHRESH\endcsname{\reviewed{}}
\expandafter\def\csname GW251021_032215_PYCBCMEETSPASTROTHRESH\endcsname{\reviewed{}}
\expandafter\def\csname GW251026_211605_PYCBCMEETSPASTROTHRESH\endcsname{\reviewed{}}
\expandafter\def\csname GW251031_185915_PYCBCMEETSPASTROTHRESH\endcsname{\reviewed{}}
\expandafter\def\csname GW251103_220526_PYCBCMEETSPASTROTHRESH\endcsname{\reviewed{}}
\expandafter\def\csname GW251105_125919_PYCBCMEETSPASTROTHRESH\endcsname{\reviewed{}}
\expandafter\def\csname GW251108_103243_PYCBCMEETSPASTROTHRESH\endcsname{\reviewed{}}
\expandafter\def\csname GW251108_173726_PYCBCMEETSPASTROTHRESH\endcsname{\reviewed{}}
\expandafter\def\csname GW251108_191328_PYCBCMEETSPASTROTHRESH\endcsname{\reviewed{}}
\expandafter\def\csname GW251110_054357_PYCBCMEETSPASTROTHRESH\endcsname{\reviewed{}}
\expandafter\def\csname GW251116_232221_PYCBCMEETSPASTROTHRESH\endcsname{\reviewed{}}
\expandafter\def\csname GW251117_213833_PYCBCMEETSPASTROTHRESH\endcsname{\reviewed{}}

\expandafter\def\csname GW250129_035022_PYCBCPBBH\endcsname{\reviewed{\text{--}}}
\expandafter\def\csname GW250129_170803_PYCBCPBBH\endcsname{\reviewed{\text{--}}}
\expandafter\def\csname GW250131_031041_PYCBCPBBH\endcsname{\reviewed{0.56}}
\expandafter\def\csname GW250202_184902_PYCBCPBBH\endcsname{\reviewed{0.94}}
\expandafter\def\csname GW250204_052240_PYCBCPBBH\endcsname{\reviewed{0.56}}
\expandafter\def\csname GW250204_055259_PYCBCPBBH\endcsname{\reviewed{\ensuremath{>0.99}}}
\expandafter\def\csname GW250205_103541_PYCBCPBBH\endcsname{\reviewed{0.89}}
\expandafter\def\csname GW250205_215215_PYCBCPBBH\endcsname{\reviewed{\ensuremath{>0.99}}}
\expandafter\def\csname GW250206_212530_PYCBCPBBH\endcsname{\reviewed{\text{--}}}
\expandafter\def\csname GW250207_115645_PYCBCPBBH\endcsname{\reviewed{\ensuremath{>0.99}}}
\expandafter\def\csname GW250207_160944_PYCBCPBBH\endcsname{\reviewed{0.09}}
\expandafter\def\csname GW250208_035106_PYCBCPBBH\endcsname{\reviewed{\text{--}}}
\expandafter\def\csname GW250208_112702_PYCBCPBBH\endcsname{\reviewed{\text{--}}}
\expandafter\def\csname GW250209_211438_PYCBCPBBH\endcsname{\reviewed{0.56}}
\expandafter\def\csname GW250210_123213_PYCBCPBBH\endcsname{\reviewed{\text{--}}}
\expandafter\def\csname GW250211_022546_PYCBCPBBH\endcsname{\reviewed{0.99}}
\expandafter\def\csname GW250211_043543_PYCBCPBBH\endcsname{\reviewed{\ensuremath{>0.99}}}
\expandafter\def\csname GW250213_151127_PYCBCPBBH\endcsname{\reviewed{0.81}}
\expandafter\def\csname GW250226_224838_PYCBCPBBH\endcsname{\reviewed{\ensuremath{>0.99}}}
\expandafter\def\csname GW250227_001245_PYCBCPBBH\endcsname{\reviewed{\ensuremath{>0.99}}}
\expandafter\def\csname GW250228_013839_PYCBCPBBH\endcsname{\reviewed{0.12}}
\expandafter\def\csname GW250304_014131_PYCBCPBBH\endcsname{\reviewed{0.98}}
\expandafter\def\csname GW250304_062245_PYCBCPBBH\endcsname{\reviewed{0.98}}
\expandafter\def\csname GW250313_022623_PYCBCPBBH\endcsname{\reviewed{0.09}}
\expandafter\def\csname GW250315_015805_PYCBCPBBH\endcsname{\reviewed{\text{--}}}
\expandafter\def\csname GW250319_062536_PYCBCPBBH\endcsname{\reviewed{\text{--}}}
\expandafter\def\csname GW250319_125814_PYCBCPBBH\endcsname{\reviewed{0.55}}
\expandafter\def\csname GW250321_024326_PYCBCPBBH\endcsname{\reviewed{\text{--}}}
\expandafter\def\csname GW250326_015406_PYCBCPBBH\endcsname{\reviewed{\ensuremath{>0.99}}}
\expandafter\def\csname GW250327_015331_PYCBCPBBH\endcsname{\reviewed{0.54}}
\expandafter\def\csname GW250328_054027_PYCBCPBBH\endcsname{\reviewed{0.85}}
\expandafter\def\csname GW250331_013448_PYCBCPBBH\endcsname{\reviewed{\ensuremath{>0.99}}}
\expandafter\def\csname GW250619_203353_PYCBCPBBH\endcsname{\reviewed{\text{--}}}
\expandafter\def\csname GW250628_182319_PYCBCPBBH\endcsname{\reviewed{0.95}}
\expandafter\def\csname GW250629_055036_PYCBCPBBH\endcsname{\reviewed{0.85}}
\expandafter\def\csname GW250629_121304_PYCBCPBBH\endcsname{\reviewed{\ensuremath{>0.99}}}
\expandafter\def\csname GW250701_203440_PYCBCPBBH\endcsname{\reviewed{\ensuremath{>0.99}}}
\expandafter\def\csname GW250701_231746_PYCBCPBBH\endcsname{\reviewed{\ensuremath{>0.99}}}
\expandafter\def\csname GW250702_133200_PYCBCPBBH\endcsname{\reviewed{0.75}}
\expandafter\def\csname GW250704_043048_PYCBCPBBH\endcsname{\reviewed{0.77}}
\expandafter\def\csname GW250704_132820_PYCBCPBBH\endcsname{\reviewed{0.07}}
\expandafter\def\csname GW250705_162956_PYCBCPBBH\endcsname{\reviewed{\ensuremath{>0.99}}}
\expandafter\def\csname GW250711_032725_PYCBCPBBH\endcsname{\reviewed{0.92}}
\expandafter\def\csname GW250711_064646_PYCBCPBBH\endcsname{\reviewed{\text{--}}}
\expandafter\def\csname GW250712_142532_PYCBCPBBH\endcsname{\reviewed{\ensuremath{>0.99}}}
\expandafter\def\csname GW250717_090104_PYCBCPBBH\endcsname{\reviewed{0.96}}
\expandafter\def\csname GW250725_040944_PYCBCPBBH\endcsname{\reviewed{\ensuremath{>0.99}}}
\expandafter\def\csname GW250725_042050_PYCBCPBBH\endcsname{\reviewed{\ensuremath{>0.99}}}
\expandafter\def\csname GW250726_082815_PYCBCPBBH\endcsname{\reviewed{\ensuremath{>0.99}}}
\expandafter\def\csname GW250727_180329_PYCBCPBBH\endcsname{\reviewed{\ensuremath{>0.99}}}
\expandafter\def\csname GW250727_200148_PYCBCPBBH\endcsname{\reviewed{\ensuremath{>0.99}}}
\expandafter\def\csname GW250727_220426_PYCBCPBBH\endcsname{\reviewed{0.06}}
\expandafter\def\csname GW250802_202512_PYCBCPBBH\endcsname{\reviewed{0.77}}
\expandafter\def\csname GW250802_223937_PYCBCPBBH\endcsname{\reviewed{0.15}}
\expandafter\def\csname GW250804_005531_PYCBCPBBH\endcsname{\reviewed{0.03}}
\expandafter\def\csname GW250805_134908_PYCBCPBBH\endcsname{\reviewed{\text{--}}}
\expandafter\def\csname GW250806_074831_PYCBCPBBH\endcsname{\reviewed{0.40}}
\expandafter\def\csname GW250810_024336_PYCBCPBBH\endcsname{\reviewed{0.08}}
\expandafter\def\csname GW250810_091103_PYCBCPBBH\endcsname{\reviewed{0.85}}
\expandafter\def\csname GW250810_142357_PYCBCPBBH\endcsname{\reviewed{0.76}}
\expandafter\def\csname GW250813_021200_PYCBCPBBH\endcsname{\reviewed{\ensuremath{>0.99}}}
\expandafter\def\csname GW250815_155141_PYCBCPBBH\endcsname{\reviewed{\text{--}}}
\expandafter\def\csname GW250816_090243_PYCBCPBBH\endcsname{\reviewed{0.67}}
\expandafter\def\csname GW250818_020858_PYCBCPBBH\endcsname{\reviewed{\ensuremath{>0.99}}}
\expandafter\def\csname GW250827_012757_PYCBCPBBH\endcsname{\reviewed{\ensuremath{>0.99}}}
\expandafter\def\csname GW250827_224940_PYCBCPBBH\endcsname{\reviewed{\ensuremath{>0.99}}}
\expandafter\def\csname GW250830_032709_PYCBCPBBH\endcsname{\reviewed{\ensuremath{>0.99}}}
\expandafter\def\csname GW250830_102418_PYCBCPBBH\endcsname{\reviewed{0.84}}
\expandafter\def\csname GW250901_185941_PYCBCPBBH\endcsname{\reviewed{\ensuremath{>0.99}}}
\expandafter\def\csname GW250903_191818_PYCBCPBBH\endcsname{\reviewed{0.84}}
\expandafter\def\csname GW250904_033307_PYCBCPBBH\endcsname{\reviewed{\ensuremath{>0.99}}}
\expandafter\def\csname GW250904_102208_PYCBCPBBH\endcsname{\reviewed{\ensuremath{>0.99}}}
\expandafter\def\csname GW250904_134952_PYCBCPBBH\endcsname{\reviewed{\ensuremath{>0.99}}}
\expandafter\def\csname GW250906_122359_PYCBCPBBH\endcsname{\reviewed{0.79}}
\expandafter\def\csname GW250908_143428_PYCBCPBBH\endcsname{\reviewed{0.97}}
\expandafter\def\csname GW250911_074639_PYCBCPBBH\endcsname{\reviewed{0.85}}
\expandafter\def\csname GW250912_064008_PYCBCPBBH\endcsname{\reviewed{\ensuremath{>0.99}}}
\expandafter\def\csname GW250912_200417_PYCBCPBBH\endcsname{\reviewed{0.01}}
\expandafter\def\csname GW250917_132154_PYCBCPBBH\endcsname{\reviewed{0.89}}
\expandafter\def\csname GW250926_021111_PYCBCPBBH\endcsname{\reviewed{0.25}}
\expandafter\def\csname GW250927_152448_PYCBCPBBH\endcsname{\reviewed{\ensuremath{>0.99}}}
\expandafter\def\csname GW250927_173041_PYCBCPBBH\endcsname{\reviewed{0.99}}
\expandafter\def\csname GW250929_002732_PYCBCPBBH\endcsname{\reviewed{0.65}}
\expandafter\def\csname GW250929_024108_PYCBCPBBH\endcsname{\reviewed{0.26}}
\expandafter\def\csname GW251006_233717_PYCBCPBBH\endcsname{\reviewed{0.88}}
\expandafter\def\csname GW251007_073016_PYCBCPBBH\endcsname{\reviewed{\text{--}}}
\expandafter\def\csname GW251013_024414_PYCBCPBBH\endcsname{\reviewed{\ensuremath{>0.99}}}
\expandafter\def\csname GW251014_113323_PYCBCPBBH\endcsname{\reviewed{\ensuremath{>0.99}}}
\expandafter\def\csname GW251016_125505_PYCBCPBBH\endcsname{\reviewed{\text{--}}}
\expandafter\def\csname GW251018_152547_PYCBCPBBH\endcsname{\reviewed{\ensuremath{>0.99}}}
\expandafter\def\csname GW251021_032215_PYCBCPBBH\endcsname{\reviewed{0.95}}
\expandafter\def\csname GW251026_211605_PYCBCPBBH\endcsname{\reviewed{0.96}}
\expandafter\def\csname GW251031_185915_PYCBCPBBH\endcsname{\reviewed{\ensuremath{>0.99}}}
\expandafter\def\csname GW251103_220526_PYCBCPBBH\endcsname{\reviewed{\ensuremath{>0.99}}}
\expandafter\def\csname GW251105_125919_PYCBCPBBH\endcsname{\reviewed{\ensuremath{>0.99}}}
\expandafter\def\csname GW251108_103243_PYCBCPBBH\endcsname{\reviewed{0.92}}
\expandafter\def\csname GW251108_173726_PYCBCPBBH\endcsname{\reviewed{\text{--}}}
\expandafter\def\csname GW251108_191328_PYCBCPBBH\endcsname{\reviewed{\ensuremath{>0.99}}}
\expandafter\def\csname GW251110_054357_PYCBCPBBH\endcsname{\reviewed{0.79}}
\expandafter\def\csname GW251116_232221_PYCBCPBBH\endcsname{\reviewed{\ensuremath{>0.99}}}
\expandafter\def\csname GW251117_213833_PYCBCPBBH\endcsname{\reviewed{\ensuremath{>0.99}}}
\newcommand{\PYCBCPBBH}[1]{\csname #1_PYCBCPBBH\endcsname}

\expandafter\def\csname GW250129_035022_PYCBCPBNS\endcsname{\reviewed{\text{--}}}
\expandafter\def\csname GW250129_170803_PYCBCPBNS\endcsname{\reviewed{\text{--}}}
\expandafter\def\csname GW250131_031041_PYCBCPBNS\endcsname{\reviewed{\ensuremath{<0.01}}}
\expandafter\def\csname GW250202_184902_PYCBCPBNS\endcsname{\reviewed{\ensuremath{<0.01}}}
\expandafter\def\csname GW250204_052240_PYCBCPBNS\endcsname{\reviewed{\ensuremath{<0.01}}}
\expandafter\def\csname GW250204_055259_PYCBCPBNS\endcsname{\reviewed{\ensuremath{<0.01}}}
\expandafter\def\csname GW250205_103541_PYCBCPBNS\endcsname{\reviewed{\ensuremath{<0.01}}}
\expandafter\def\csname GW250205_215215_PYCBCPBNS\endcsname{\reviewed{\ensuremath{<0.01}}}
\expandafter\def\csname GW250206_212530_PYCBCPBNS\endcsname{\reviewed{\text{--}}}
\expandafter\def\csname GW250207_115645_PYCBCPBNS\endcsname{\reviewed{\ensuremath{<0.01}}}
\expandafter\def\csname GW250207_160944_PYCBCPBNS\endcsname{\reviewed{\ensuremath{<0.01}}}
\expandafter\def\csname GW250208_035106_PYCBCPBNS\endcsname{\reviewed{\text{--}}}
\expandafter\def\csname GW250208_112702_PYCBCPBNS\endcsname{\reviewed{\text{--}}}
\expandafter\def\csname GW250209_211438_PYCBCPBNS\endcsname{\reviewed{\ensuremath{<0.01}}}
\expandafter\def\csname GW250210_123213_PYCBCPBNS\endcsname{\reviewed{\text{--}}}
\expandafter\def\csname GW250211_022546_PYCBCPBNS\endcsname{\reviewed{\ensuremath{<0.01}}}
\expandafter\def\csname GW250211_043543_PYCBCPBNS\endcsname{\reviewed{\ensuremath{<0.01}}}
\expandafter\def\csname GW250213_151127_PYCBCPBNS\endcsname{\reviewed{\ensuremath{<0.01}}}
\expandafter\def\csname GW250226_224838_PYCBCPBNS\endcsname{\reviewed{\ensuremath{<0.01}}}
\expandafter\def\csname GW250227_001245_PYCBCPBNS\endcsname{\reviewed{\ensuremath{<0.01}}}
\expandafter\def\csname GW250228_013839_PYCBCPBNS\endcsname{\reviewed{\ensuremath{<0.01}}}
\expandafter\def\csname GW250304_014131_PYCBCPBNS\endcsname{\reviewed{\ensuremath{<0.01}}}
\expandafter\def\csname GW250304_062245_PYCBCPBNS\endcsname{\reviewed{\ensuremath{<0.01}}}
\expandafter\def\csname GW250313_022623_PYCBCPBNS\endcsname{\reviewed{\ensuremath{<0.01}}}
\expandafter\def\csname GW250315_015805_PYCBCPBNS\endcsname{\reviewed{\text{--}}}
\expandafter\def\csname GW250319_062536_PYCBCPBNS\endcsname{\reviewed{\text{--}}}
\expandafter\def\csname GW250319_125814_PYCBCPBNS\endcsname{\reviewed{\ensuremath{<0.01}}}
\expandafter\def\csname GW250321_024326_PYCBCPBNS\endcsname{\reviewed{\text{--}}}
\expandafter\def\csname GW250326_015406_PYCBCPBNS\endcsname{\reviewed{\ensuremath{<0.01}}}
\expandafter\def\csname GW250327_015331_PYCBCPBNS\endcsname{\reviewed{\ensuremath{<0.01}}}
\expandafter\def\csname GW250328_054027_PYCBCPBNS\endcsname{\reviewed{\ensuremath{<0.01}}}
\expandafter\def\csname GW250331_013448_PYCBCPBNS\endcsname{\reviewed{\ensuremath{<0.01}}}
\expandafter\def\csname GW250619_203353_PYCBCPBNS\endcsname{\reviewed{\text{--}}}
\expandafter\def\csname GW250628_182319_PYCBCPBNS\endcsname{\reviewed{\ensuremath{<0.01}}}
\expandafter\def\csname GW250629_055036_PYCBCPBNS\endcsname{\reviewed{\ensuremath{<0.01}}}
\expandafter\def\csname GW250629_121304_PYCBCPBNS\endcsname{\reviewed{\ensuremath{<0.01}}}
\expandafter\def\csname GW250701_203440_PYCBCPBNS\endcsname{\reviewed{\ensuremath{<0.01}}}
\expandafter\def\csname GW250701_231746_PYCBCPBNS\endcsname{\reviewed{\ensuremath{<0.01}}}
\expandafter\def\csname GW250702_133200_PYCBCPBNS\endcsname{\reviewed{\ensuremath{<0.01}}}
\expandafter\def\csname GW250704_043048_PYCBCPBNS\endcsname{\reviewed{\ensuremath{<0.01}}}
\expandafter\def\csname GW250704_132820_PYCBCPBNS\endcsname{\reviewed{\ensuremath{<0.01}}}
\expandafter\def\csname GW250705_162956_PYCBCPBNS\endcsname{\reviewed{\ensuremath{<0.01}}}
\expandafter\def\csname GW250711_032725_PYCBCPBNS\endcsname{\reviewed{\ensuremath{<0.01}}}
\expandafter\def\csname GW250711_064646_PYCBCPBNS\endcsname{\reviewed{\text{--}}}
\expandafter\def\csname GW250712_142532_PYCBCPBNS\endcsname{\reviewed{\ensuremath{<0.01}}}
\expandafter\def\csname GW250717_090104_PYCBCPBNS\endcsname{\reviewed{\ensuremath{<0.01}}}
\expandafter\def\csname GW250725_040944_PYCBCPBNS\endcsname{\reviewed{\ensuremath{<0.01}}}
\expandafter\def\csname GW250725_042050_PYCBCPBNS\endcsname{\reviewed{\ensuremath{<0.01}}}
\expandafter\def\csname GW250726_082815_PYCBCPBNS\endcsname{\reviewed{\ensuremath{<0.01}}}
\expandafter\def\csname GW250727_180329_PYCBCPBNS\endcsname{\reviewed{\ensuremath{<0.01}}}
\expandafter\def\csname GW250727_200148_PYCBCPBNS\endcsname{\reviewed{\ensuremath{<0.01}}}
\expandafter\def\csname GW250727_220426_PYCBCPBNS\endcsname{\reviewed{\ensuremath{<0.01}}}
\expandafter\def\csname GW250802_202512_PYCBCPBNS\endcsname{\reviewed{\ensuremath{<0.01}}}
\expandafter\def\csname GW250802_223937_PYCBCPBNS\endcsname{\reviewed{\ensuremath{<0.01}}}
\expandafter\def\csname GW250804_005531_PYCBCPBNS\endcsname{\reviewed{\ensuremath{<0.01}}}
\expandafter\def\csname GW250805_134908_PYCBCPBNS\endcsname{\reviewed{\text{--}}}
\expandafter\def\csname GW250806_074831_PYCBCPBNS\endcsname{\reviewed{\ensuremath{<0.01}}}
\expandafter\def\csname GW250810_024336_PYCBCPBNS\endcsname{\reviewed{\ensuremath{<0.01}}}
\expandafter\def\csname GW250810_091103_PYCBCPBNS\endcsname{\reviewed{\ensuremath{<0.01}}}
\expandafter\def\csname GW250810_142357_PYCBCPBNS\endcsname{\reviewed{\ensuremath{<0.01}}}
\expandafter\def\csname GW250813_021200_PYCBCPBNS\endcsname{\reviewed{\ensuremath{<0.01}}}
\expandafter\def\csname GW250815_155141_PYCBCPBNS\endcsname{\reviewed{\text{--}}}
\expandafter\def\csname GW250816_090243_PYCBCPBNS\endcsname{\reviewed{\ensuremath{<0.01}}}
\expandafter\def\csname GW250818_020858_PYCBCPBNS\endcsname{\reviewed{\ensuremath{<0.01}}}
\expandafter\def\csname GW250827_012757_PYCBCPBNS\endcsname{\reviewed{\ensuremath{<0.01}}}
\expandafter\def\csname GW250827_224940_PYCBCPBNS\endcsname{\reviewed{\ensuremath{<0.01}}}
\expandafter\def\csname GW250830_032709_PYCBCPBNS\endcsname{\reviewed{\ensuremath{<0.01}}}
\expandafter\def\csname GW250830_102418_PYCBCPBNS\endcsname{\reviewed{\ensuremath{<0.01}}}
\expandafter\def\csname GW250901_185941_PYCBCPBNS\endcsname{\reviewed{\ensuremath{<0.01}}}
\expandafter\def\csname GW250903_191818_PYCBCPBNS\endcsname{\reviewed{\ensuremath{<0.01}}}
\expandafter\def\csname GW250904_033307_PYCBCPBNS\endcsname{\reviewed{\ensuremath{<0.01}}}
\expandafter\def\csname GW250904_102208_PYCBCPBNS\endcsname{\reviewed{\ensuremath{<0.01}}}
\expandafter\def\csname GW250904_134952_PYCBCPBNS\endcsname{\reviewed{\ensuremath{<0.01}}}
\expandafter\def\csname GW250906_122359_PYCBCPBNS\endcsname{\reviewed{\ensuremath{<0.01}}}
\expandafter\def\csname GW250908_143428_PYCBCPBNS\endcsname{\reviewed{\ensuremath{<0.01}}}
\expandafter\def\csname GW250911_074639_PYCBCPBNS\endcsname{\reviewed{\ensuremath{<0.01}}}
\expandafter\def\csname GW250912_064008_PYCBCPBNS\endcsname{\reviewed{\ensuremath{<0.01}}}
\expandafter\def\csname GW250912_200417_PYCBCPBNS\endcsname{\reviewed{\ensuremath{<0.01}}}
\expandafter\def\csname GW250917_132154_PYCBCPBNS\endcsname{\reviewed{\ensuremath{<0.01}}}
\expandafter\def\csname GW250926_021111_PYCBCPBNS\endcsname{\reviewed{\ensuremath{<0.01}}}
\expandafter\def\csname GW250927_152448_PYCBCPBNS\endcsname{\reviewed{\ensuremath{<0.01}}}
\expandafter\def\csname GW250927_173041_PYCBCPBNS\endcsname{\reviewed{\ensuremath{<0.01}}}
\expandafter\def\csname GW250929_002732_PYCBCPBNS\endcsname{\reviewed{\ensuremath{<0.01}}}
\expandafter\def\csname GW250929_024108_PYCBCPBNS\endcsname{\reviewed{\ensuremath{<0.01}}}
\expandafter\def\csname GW251006_233717_PYCBCPBNS\endcsname{\reviewed{\ensuremath{<0.01}}}
\expandafter\def\csname GW251007_073016_PYCBCPBNS\endcsname{\reviewed{\text{--}}}
\expandafter\def\csname GW251013_024414_PYCBCPBNS\endcsname{\reviewed{\ensuremath{<0.01}}}
\expandafter\def\csname GW251014_113323_PYCBCPBNS\endcsname{\reviewed{\ensuremath{<0.01}}}
\expandafter\def\csname GW251016_125505_PYCBCPBNS\endcsname{\reviewed{\text{--}}}
\expandafter\def\csname GW251018_152547_PYCBCPBNS\endcsname{\reviewed{\ensuremath{<0.01}}}
\expandafter\def\csname GW251021_032215_PYCBCPBNS\endcsname{\reviewed{\ensuremath{<0.01}}}
\expandafter\def\csname GW251026_211605_PYCBCPBNS\endcsname{\reviewed{\ensuremath{<0.01}}}
\expandafter\def\csname GW251031_185915_PYCBCPBNS\endcsname{\reviewed{\ensuremath{<0.01}}}
\expandafter\def\csname GW251103_220526_PYCBCPBNS\endcsname{\reviewed{\ensuremath{<0.01}}}
\expandafter\def\csname GW251105_125919_PYCBCPBNS\endcsname{\reviewed{\ensuremath{<0.01}}}
\expandafter\def\csname GW251108_103243_PYCBCPBNS\endcsname{\reviewed{\ensuremath{<0.01}}}
\expandafter\def\csname GW251108_173726_PYCBCPBNS\endcsname{\reviewed{\text{--}}}
\expandafter\def\csname GW251108_191328_PYCBCPBNS\endcsname{\reviewed{\ensuremath{<0.01}}}
\expandafter\def\csname GW251110_054357_PYCBCPBNS\endcsname{\reviewed{\ensuremath{<0.01}}}
\expandafter\def\csname GW251116_232221_PYCBCPBNS\endcsname{\reviewed{\ensuremath{<0.01}}}
\expandafter\def\csname GW251117_213833_PYCBCPBNS\endcsname{\reviewed{\ensuremath{<0.01}}}
\newcommand{\PYCBCPBNS}[1]{\csname #1_PYCBCPBNS\endcsname}

\expandafter\def\csname GW250129_035022_PYCBCPNSBH\endcsname{\reviewed{\text{--}}}
\expandafter\def\csname GW250129_170803_PYCBCPNSBH\endcsname{\reviewed{\text{--}}}
\expandafter\def\csname GW250131_031041_PYCBCPNSBH\endcsname{\reviewed{\ensuremath{<0.01}}}
\expandafter\def\csname GW250202_184902_PYCBCPNSBH\endcsname{\reviewed{\ensuremath{<0.01}}}
\expandafter\def\csname GW250204_052240_PYCBCPNSBH\endcsname{\reviewed{\ensuremath{<0.01}}}
\expandafter\def\csname GW250204_055259_PYCBCPNSBH\endcsname{\reviewed{\ensuremath{<0.01}}}
\expandafter\def\csname GW250205_103541_PYCBCPNSBH\endcsname{\reviewed{0.11}}
\expandafter\def\csname GW250205_215215_PYCBCPNSBH\endcsname{\reviewed{\ensuremath{<0.01}}}
\expandafter\def\csname GW250206_212530_PYCBCPNSBH\endcsname{\reviewed{\text{--}}}
\expandafter\def\csname GW250207_115645_PYCBCPNSBH\endcsname{\reviewed{\ensuremath{<0.01}}}
\expandafter\def\csname GW250207_160944_PYCBCPNSBH\endcsname{\reviewed{\ensuremath{<0.01}}}
\expandafter\def\csname GW250208_035106_PYCBCPNSBH\endcsname{\reviewed{\text{--}}}
\expandafter\def\csname GW250208_112702_PYCBCPNSBH\endcsname{\reviewed{\text{--}}}
\expandafter\def\csname GW250209_211438_PYCBCPNSBH\endcsname{\reviewed{\ensuremath{<0.01}}}
\expandafter\def\csname GW250210_123213_PYCBCPNSBH\endcsname{\reviewed{\text{--}}}
\expandafter\def\csname GW250211_022546_PYCBCPNSBH\endcsname{\reviewed{0.01}}
\expandafter\def\csname GW250211_043543_PYCBCPNSBH\endcsname{\reviewed{\ensuremath{<0.01}}}
\expandafter\def\csname GW250213_151127_PYCBCPNSBH\endcsname{\reviewed{0.19}}
\expandafter\def\csname GW250226_224838_PYCBCPNSBH\endcsname{\reviewed{\ensuremath{<0.01}}}
\expandafter\def\csname GW250227_001245_PYCBCPNSBH\endcsname{\reviewed{\ensuremath{<0.01}}}
\expandafter\def\csname GW250228_013839_PYCBCPNSBH\endcsname{\reviewed{\ensuremath{<0.01}}}
\expandafter\def\csname GW250304_014131_PYCBCPNSBH\endcsname{\reviewed{\ensuremath{<0.01}}}
\expandafter\def\csname GW250304_062245_PYCBCPNSBH\endcsname{\reviewed{\ensuremath{<0.01}}}
\expandafter\def\csname GW250313_022623_PYCBCPNSBH\endcsname{\reviewed{\ensuremath{<0.01}}}
\expandafter\def\csname GW250315_015805_PYCBCPNSBH\endcsname{\reviewed{\text{--}}}
\expandafter\def\csname GW250319_062536_PYCBCPNSBH\endcsname{\reviewed{\text{--}}}
\expandafter\def\csname GW250319_125814_PYCBCPNSBH\endcsname{\reviewed{\ensuremath{<0.01}}}
\expandafter\def\csname GW250321_024326_PYCBCPNSBH\endcsname{\reviewed{\text{--}}}
\expandafter\def\csname GW250326_015406_PYCBCPNSBH\endcsname{\reviewed{\ensuremath{<0.01}}}
\expandafter\def\csname GW250327_015331_PYCBCPNSBH\endcsname{\reviewed{\ensuremath{<0.01}}}
\expandafter\def\csname GW250328_054027_PYCBCPNSBH\endcsname{\reviewed{0.15}}
\expandafter\def\csname GW250331_013448_PYCBCPNSBH\endcsname{\reviewed{\ensuremath{<0.01}}}
\expandafter\def\csname GW250619_203353_PYCBCPNSBH\endcsname{\reviewed{\text{--}}}
\expandafter\def\csname GW250628_182319_PYCBCPNSBH\endcsname{\reviewed{0.05}}
\expandafter\def\csname GW250629_055036_PYCBCPNSBH\endcsname{\reviewed{\ensuremath{<0.01}}}
\expandafter\def\csname GW250629_121304_PYCBCPNSBH\endcsname{\reviewed{\ensuremath{<0.01}}}
\expandafter\def\csname GW250701_203440_PYCBCPNSBH\endcsname{\reviewed{\ensuremath{<0.01}}}
\expandafter\def\csname GW250701_231746_PYCBCPNSBH\endcsname{\reviewed{\ensuremath{<0.01}}}
\expandafter\def\csname GW250702_133200_PYCBCPNSBH\endcsname{\reviewed{\ensuremath{<0.01}}}
\expandafter\def\csname GW250704_043048_PYCBCPNSBH\endcsname{\reviewed{0.23}}
\expandafter\def\csname GW250704_132820_PYCBCPNSBH\endcsname{\reviewed{\ensuremath{<0.01}}}
\expandafter\def\csname GW250705_162956_PYCBCPNSBH\endcsname{\reviewed{\ensuremath{<0.01}}}
\expandafter\def\csname GW250711_032725_PYCBCPNSBH\endcsname{\reviewed{\ensuremath{<0.01}}}
\expandafter\def\csname GW250711_064646_PYCBCPNSBH\endcsname{\reviewed{\text{--}}}
\expandafter\def\csname GW250712_142532_PYCBCPNSBH\endcsname{\reviewed{\ensuremath{<0.01}}}
\expandafter\def\csname GW250717_090104_PYCBCPNSBH\endcsname{\reviewed{\ensuremath{<0.01}}}
\expandafter\def\csname GW250725_040944_PYCBCPNSBH\endcsname{\reviewed{\ensuremath{<0.01}}}
\expandafter\def\csname GW250725_042050_PYCBCPNSBH\endcsname{\reviewed{\ensuremath{<0.01}}}
\expandafter\def\csname GW250726_082815_PYCBCPNSBH\endcsname{\reviewed{\ensuremath{<0.01}}}
\expandafter\def\csname GW250727_180329_PYCBCPNSBH\endcsname{\reviewed{\ensuremath{<0.01}}}
\expandafter\def\csname GW250727_200148_PYCBCPNSBH\endcsname{\reviewed{\ensuremath{<0.01}}}
\expandafter\def\csname GW250727_220426_PYCBCPNSBH\endcsname{\reviewed{\ensuremath{<0.01}}}
\expandafter\def\csname GW250802_202512_PYCBCPNSBH\endcsname{\reviewed{\ensuremath{<0.01}}}
\expandafter\def\csname GW250802_223937_PYCBCPNSBH\endcsname{\reviewed{\ensuremath{<0.01}}}
\expandafter\def\csname GW250804_005531_PYCBCPNSBH\endcsname{\reviewed{0.52}}
\expandafter\def\csname GW250805_134908_PYCBCPNSBH\endcsname{\reviewed{\text{--}}}
\expandafter\def\csname GW250806_074831_PYCBCPNSBH\endcsname{\reviewed{\ensuremath{<0.01}}}
\expandafter\def\csname GW250810_024336_PYCBCPNSBH\endcsname{\reviewed{\ensuremath{<0.01}}}
\expandafter\def\csname GW250810_091103_PYCBCPNSBH\endcsname{\reviewed{\ensuremath{<0.01}}}
\expandafter\def\csname GW250810_142357_PYCBCPNSBH\endcsname{\reviewed{0.24}}
\expandafter\def\csname GW250813_021200_PYCBCPNSBH\endcsname{\reviewed{\ensuremath{<0.01}}}
\expandafter\def\csname GW250815_155141_PYCBCPNSBH\endcsname{\reviewed{\text{--}}}
\expandafter\def\csname GW250816_090243_PYCBCPNSBH\endcsname{\reviewed{\ensuremath{<0.01}}}
\expandafter\def\csname GW250818_020858_PYCBCPNSBH\endcsname{\reviewed{\ensuremath{<0.01}}}
\expandafter\def\csname GW250827_012757_PYCBCPNSBH\endcsname{\reviewed{\ensuremath{<0.01}}}
\expandafter\def\csname GW250827_224940_PYCBCPNSBH\endcsname{\reviewed{\ensuremath{<0.01}}}
\expandafter\def\csname GW250830_032709_PYCBCPNSBH\endcsname{\reviewed{\ensuremath{<0.01}}}
\expandafter\def\csname GW250830_102418_PYCBCPNSBH\endcsname{\reviewed{0.16}}
\expandafter\def\csname GW250901_185941_PYCBCPNSBH\endcsname{\reviewed{\ensuremath{<0.01}}}
\expandafter\def\csname GW250903_191818_PYCBCPNSBH\endcsname{\reviewed{\ensuremath{<0.01}}}
\expandafter\def\csname GW250904_033307_PYCBCPNSBH\endcsname{\reviewed{\ensuremath{<0.01}}}
\expandafter\def\csname GW250904_102208_PYCBCPNSBH\endcsname{\reviewed{\ensuremath{<0.01}}}
\expandafter\def\csname GW250904_134952_PYCBCPNSBH\endcsname{\reviewed{\ensuremath{<0.01}}}
\expandafter\def\csname GW250906_122359_PYCBCPNSBH\endcsname{\reviewed{0.21}}
\expandafter\def\csname GW250908_143428_PYCBCPNSBH\endcsname{\reviewed{\ensuremath{<0.01}}}
\expandafter\def\csname GW250911_074639_PYCBCPNSBH\endcsname{\reviewed{0.15}}
\expandafter\def\csname GW250912_064008_PYCBCPNSBH\endcsname{\reviewed{\ensuremath{<0.01}}}
\expandafter\def\csname GW250912_200417_PYCBCPNSBH\endcsname{\reviewed{\ensuremath{<0.01}}}
\expandafter\def\csname GW250917_132154_PYCBCPNSBH\endcsname{\reviewed{0.11}}
\expandafter\def\csname GW250926_021111_PYCBCPNSBH\endcsname{\reviewed{\ensuremath{<0.01}}}
\expandafter\def\csname GW250927_152448_PYCBCPNSBH\endcsname{\reviewed{\ensuremath{<0.01}}}
\expandafter\def\csname GW250927_173041_PYCBCPNSBH\endcsname{\reviewed{\ensuremath{<0.01}}}
\expandafter\def\csname GW250929_002732_PYCBCPNSBH\endcsname{\reviewed{\ensuremath{<0.01}}}
\expandafter\def\csname GW250929_024108_PYCBCPNSBH\endcsname{\reviewed{\ensuremath{<0.01}}}
\expandafter\def\csname GW251006_233717_PYCBCPNSBH\endcsname{\reviewed{0.12}}
\expandafter\def\csname GW251007_073016_PYCBCPNSBH\endcsname{\reviewed{\text{--}}}
\expandafter\def\csname GW251013_024414_PYCBCPNSBH\endcsname{\reviewed{\ensuremath{<0.01}}}
\expandafter\def\csname GW251014_113323_PYCBCPNSBH\endcsname{\reviewed{\ensuremath{<0.01}}}
\expandafter\def\csname GW251016_125505_PYCBCPNSBH\endcsname{\reviewed{\text{--}}}
\expandafter\def\csname GW251018_152547_PYCBCPNSBH\endcsname{\reviewed{\ensuremath{<0.01}}}
\expandafter\def\csname GW251021_032215_PYCBCPNSBH\endcsname{\reviewed{\ensuremath{<0.01}}}
\expandafter\def\csname GW251026_211605_PYCBCPNSBH\endcsname{\reviewed{0.04}}
\expandafter\def\csname GW251031_185915_PYCBCPNSBH\endcsname{\reviewed{\ensuremath{<0.01}}}
\expandafter\def\csname GW251103_220526_PYCBCPNSBH\endcsname{\reviewed{\ensuremath{<0.01}}}
\expandafter\def\csname GW251105_125919_PYCBCPNSBH\endcsname{\reviewed{\ensuremath{<0.01}}}
\expandafter\def\csname GW251108_103243_PYCBCPNSBH\endcsname{\reviewed{0.08}}
\expandafter\def\csname GW251108_173726_PYCBCPNSBH\endcsname{\reviewed{\text{--}}}
\expandafter\def\csname GW251108_191328_PYCBCPNSBH\endcsname{\reviewed{\ensuremath{<0.01}}}
\expandafter\def\csname GW251110_054357_PYCBCPNSBH\endcsname{\reviewed{\ensuremath{<0.01}}}
\expandafter\def\csname GW251116_232221_PYCBCPNSBH\endcsname{\reviewed{\ensuremath{<0.01}}}
\expandafter\def\csname GW251117_213833_PYCBCPNSBH\endcsname{\reviewed{\ensuremath{<0.01}}}
\newcommand{\PYCBCPNSBH}[1]{\csname #1_PYCBCPNSBH\endcsname}

\DeclareRobustCommand{\NUMCWB}{\reviewed{45}}

\DeclareRobustCommand{\NUMGSTLAL}{\reviewed{83}}

\DeclareRobustCommand{\NUMMBTA}{\reviewed{67}}

\DeclareRobustCommand{\NUMPYCBC}{\reviewed{74}}

\DeclareRobustCommand{\NUMUNIQUECWBEVENTS}{\reviewed{3}}

\expandafter\def\csname GW250711_064646_UNIQUECWBEVENTS\endcsname{\reviewed{}}
\expandafter\def\csname GW250815_155141_UNIQUECWBEVENTS\endcsname{\reviewed{}}
\expandafter\def\csname GW251108_173726_UNIQUECWBEVENTS\endcsname{\reviewed{}}

\DeclareRobustCommand{\NUMUNIQUEGSTLALEVENTS}{\reviewed{13}}

\expandafter\def\csname GW250129_170803_UNIQUEGSTLALEVENTS\endcsname{\reviewed{}}
\expandafter\def\csname GW250210_123213_UNIQUEGSTLALEVENTS\endcsname{\reviewed{}}
\expandafter\def\csname GW250228_013839_UNIQUEGSTLALEVENTS\endcsname{\reviewed{}}
\expandafter\def\csname GW250313_022623_UNIQUEGSTLALEVENTS\endcsname{\reviewed{}}
\expandafter\def\csname GW250315_015805_UNIQUEGSTLALEVENTS\endcsname{\reviewed{}}
\expandafter\def\csname GW250321_024326_UNIQUEGSTLALEVENTS\endcsname{\reviewed{}}
\expandafter\def\csname GW250619_203353_UNIQUEGSTLALEVENTS\endcsname{\reviewed{}}
\expandafter\def\csname GW250802_223937_UNIQUEGSTLALEVENTS\endcsname{\reviewed{}}
\expandafter\def\csname GW250806_074831_UNIQUEGSTLALEVENTS\endcsname{\reviewed{}}
\expandafter\def\csname GW250810_024336_UNIQUEGSTLALEVENTS\endcsname{\reviewed{}}
\expandafter\def\csname GW250912_200417_UNIQUEGSTLALEVENTS\endcsname{\reviewed{}}
\expandafter\def\csname GW250926_021111_UNIQUEGSTLALEVENTS\endcsname{\reviewed{}}
\expandafter\def\csname GW251016_125505_UNIQUEGSTLALEVENTS\endcsname{\reviewed{}}

\DeclareRobustCommand{\NUMUNIQUEMBTAEVENTS}{\reviewed{4}}

\expandafter\def\csname GW250206_212530_UNIQUEMBTAEVENTS\endcsname{\reviewed{}}
\expandafter\def\csname GW250727_220426_UNIQUEMBTAEVENTS\endcsname{\reviewed{}}
\expandafter\def\csname GW250805_134908_UNIQUEMBTAEVENTS\endcsname{\reviewed{}}
\expandafter\def\csname GW251007_073016_UNIQUEMBTAEVENTS\endcsname{\reviewed{}}

\DeclareRobustCommand{\NUMUNIQUEPYCBCEVENTS}{\reviewed{7}}

\expandafter\def\csname GW250131_031041_UNIQUEPYCBCEVENTS\endcsname{\reviewed{}}
\expandafter\def\csname GW250209_211438_UNIQUEPYCBCEVENTS\endcsname{\reviewed{}}
\expandafter\def\csname GW250319_125814_UNIQUEPYCBCEVENTS\endcsname{\reviewed{}}
\expandafter\def\csname GW250804_005531_UNIQUEPYCBCEVENTS\endcsname{\reviewed{}}
\expandafter\def\csname GW250810_091103_UNIQUEPYCBCEVENTS\endcsname{\reviewed{}}
\expandafter\def\csname GW250816_090243_UNIQUEPYCBCEVENTS\endcsname{\reviewed{}}
\expandafter\def\csname GW250903_191818_UNIQUEPYCBCEVENTS\endcsname{\reviewed{}}

\DeclareRobustCommand{\TWOPIPES}{\reviewed{74}}

\DeclareRobustCommand{\THREEPIPES}{\reviewed{60}}

\DeclareRobustCommand{\ALLCBCPIPES}{\reviewed{56}}

\DeclareRobustCommand{\ALLPIPES}{\reviewed{34}}

\expandafter\def\csname GW250129_035022_CWBMASSONE\endcsname{\reviewed{\text{--}}}
\expandafter\def\csname GW250129_170803_CWBMASSONE\endcsname{\reviewed{\text{--}}}
\expandafter\def\csname GW250131_031041_CWBMASSONE\endcsname{\reviewed{\text{--}}}
\expandafter\def\csname GW250202_184902_CWBMASSONE\endcsname{\reviewed{\text{--}}}
\expandafter\def\csname GW250204_052240_CWBMASSONE\endcsname{\reviewed{\text{--}}}
\expandafter\def\csname GW250204_055259_CWBMASSONE\endcsname{\reviewed{\text{--}}}
\expandafter\def\csname GW250205_103541_CWBMASSONE\endcsname{\reviewed{\text{--}}}
\expandafter\def\csname GW250205_215215_CWBMASSONE\endcsname{\reviewed{\text{--}}}
\expandafter\def\csname GW250206_212530_CWBMASSONE\endcsname{\reviewed{\text{--}}}
\expandafter\def\csname GW250207_115645_CWBMASSONE\endcsname{\reviewed{\text{--}}}
\expandafter\def\csname GW250207_160944_CWBMASSONE\endcsname{\reviewed{\text{--}}}
\expandafter\def\csname GW250208_035106_CWBMASSONE\endcsname{\reviewed{\text{--}}}
\expandafter\def\csname GW250208_112702_CWBMASSONE\endcsname{\reviewed{\text{--}}}
\expandafter\def\csname GW250209_211438_CWBMASSONE\endcsname{\reviewed{\text{--}}}
\expandafter\def\csname GW250210_123213_CWBMASSONE\endcsname{\reviewed{\text{--}}}
\expandafter\def\csname GW250211_022546_CWBMASSONE\endcsname{\reviewed{\text{--}}}
\expandafter\def\csname GW250211_043543_CWBMASSONE\endcsname{\reviewed{\text{--}}}
\expandafter\def\csname GW250213_151127_CWBMASSONE\endcsname{\reviewed{\text{--}}}
\expandafter\def\csname GW250226_224838_CWBMASSONE\endcsname{\reviewed{\text{--}}}
\expandafter\def\csname GW250227_001245_CWBMASSONE\endcsname{\reviewed{\text{--}}}
\expandafter\def\csname GW250228_013839_CWBMASSONE\endcsname{\reviewed{\text{--}}}
\expandafter\def\csname GW250304_014131_CWBMASSONE\endcsname{\reviewed{\text{--}}}
\expandafter\def\csname GW250304_062245_CWBMASSONE\endcsname{\reviewed{\text{--}}}
\expandafter\def\csname GW250313_022623_CWBMASSONE\endcsname{\reviewed{\text{--}}}
\expandafter\def\csname GW250315_015805_CWBMASSONE\endcsname{\reviewed{\text{--}}}
\expandafter\def\csname GW250319_062536_CWBMASSONE\endcsname{\reviewed{\text{--}}}
\expandafter\def\csname GW250319_125814_CWBMASSONE\endcsname{\reviewed{\text{--}}}
\expandafter\def\csname GW250321_024326_CWBMASSONE\endcsname{\reviewed{\text{--}}}
\expandafter\def\csname GW250326_015406_CWBMASSONE\endcsname{\reviewed{\text{--}}}
\expandafter\def\csname GW250327_015331_CWBMASSONE\endcsname{\reviewed{\text{--}}}
\expandafter\def\csname GW250328_054027_CWBMASSONE\endcsname{\reviewed{\text{--}}}
\expandafter\def\csname GW250331_013448_CWBMASSONE\endcsname{\reviewed{\text{--}}}
\expandafter\def\csname GW250619_203353_CWBMASSONE\endcsname{\reviewed{\text{--}}}
\expandafter\def\csname GW250628_182319_CWBMASSONE\endcsname{\reviewed{\text{--}}}
\expandafter\def\csname GW250629_055036_CWBMASSONE\endcsname{\reviewed{\text{--}}}
\expandafter\def\csname GW250629_121304_CWBMASSONE\endcsname{\reviewed{\text{--}}}
\expandafter\def\csname GW250701_203440_CWBMASSONE\endcsname{\reviewed{\text{--}}}
\expandafter\def\csname GW250701_231746_CWBMASSONE\endcsname{\reviewed{\text{--}}}
\expandafter\def\csname GW250702_133200_CWBMASSONE\endcsname{\reviewed{\text{--}}}
\expandafter\def\csname GW250704_043048_CWBMASSONE\endcsname{\reviewed{\text{--}}}
\expandafter\def\csname GW250704_132820_CWBMASSONE\endcsname{\reviewed{\text{--}}}
\expandafter\def\csname GW250705_162956_CWBMASSONE\endcsname{\reviewed{\text{--}}}
\expandafter\def\csname GW250711_032725_CWBMASSONE\endcsname{\reviewed{\text{--}}}
\expandafter\def\csname GW250711_064646_CWBMASSONE\endcsname{\reviewed{\text{--}}}
\expandafter\def\csname GW250712_142532_CWBMASSONE\endcsname{\reviewed{\text{--}}}
\expandafter\def\csname GW250717_090104_CWBMASSONE\endcsname{\reviewed{\text{--}}}
\expandafter\def\csname GW250725_040944_CWBMASSONE\endcsname{\reviewed{\text{--}}}
\expandafter\def\csname GW250725_042050_CWBMASSONE\endcsname{\reviewed{\text{--}}}
\expandafter\def\csname GW250726_082815_CWBMASSONE\endcsname{\reviewed{\text{--}}}
\expandafter\def\csname GW250727_180329_CWBMASSONE\endcsname{\reviewed{\text{--}}}
\expandafter\def\csname GW250727_200148_CWBMASSONE\endcsname{\reviewed{\text{--}}}
\expandafter\def\csname GW250727_220426_CWBMASSONE\endcsname{\reviewed{\text{--}}}
\expandafter\def\csname GW250802_202512_CWBMASSONE\endcsname{\reviewed{\text{--}}}
\expandafter\def\csname GW250802_223937_CWBMASSONE\endcsname{\reviewed{\text{--}}}
\expandafter\def\csname GW250804_005531_CWBMASSONE\endcsname{\reviewed{\text{--}}}
\expandafter\def\csname GW250805_134908_CWBMASSONE\endcsname{\reviewed{\text{--}}}
\expandafter\def\csname GW250806_074831_CWBMASSONE\endcsname{\reviewed{\text{--}}}
\expandafter\def\csname GW250810_024336_CWBMASSONE\endcsname{\reviewed{\text{--}}}
\expandafter\def\csname GW250810_091103_CWBMASSONE\endcsname{\reviewed{\text{--}}}
\expandafter\def\csname GW250810_142357_CWBMASSONE\endcsname{\reviewed{\text{--}}}
\expandafter\def\csname GW250813_021200_CWBMASSONE\endcsname{\reviewed{\text{--}}}
\expandafter\def\csname GW250815_155141_CWBMASSONE\endcsname{\reviewed{\text{--}}}
\expandafter\def\csname GW250816_090243_CWBMASSONE\endcsname{\reviewed{\text{--}}}
\expandafter\def\csname GW250818_020858_CWBMASSONE\endcsname{\reviewed{\text{--}}}
\expandafter\def\csname GW250827_012757_CWBMASSONE\endcsname{\reviewed{\text{--}}}
\expandafter\def\csname GW250827_224940_CWBMASSONE\endcsname{\reviewed{\text{--}}}
\expandafter\def\csname GW250830_032709_CWBMASSONE\endcsname{\reviewed{\text{--}}}
\expandafter\def\csname GW250830_102418_CWBMASSONE\endcsname{\reviewed{\text{--}}}
\expandafter\def\csname GW250901_185941_CWBMASSONE\endcsname{\reviewed{\text{--}}}
\expandafter\def\csname GW250903_191818_CWBMASSONE\endcsname{\reviewed{\text{--}}}
\expandafter\def\csname GW250904_033307_CWBMASSONE\endcsname{\reviewed{\text{--}}}
\expandafter\def\csname GW250904_102208_CWBMASSONE\endcsname{\reviewed{\text{--}}}
\expandafter\def\csname GW250904_134952_CWBMASSONE\endcsname{\reviewed{\text{--}}}
\expandafter\def\csname GW250906_122359_CWBMASSONE\endcsname{\reviewed{\text{--}}}
\expandafter\def\csname GW250908_143428_CWBMASSONE\endcsname{\reviewed{\text{--}}}
\expandafter\def\csname GW250911_074639_CWBMASSONE\endcsname{\reviewed{\text{--}}}
\expandafter\def\csname GW250912_064008_CWBMASSONE\endcsname{\reviewed{\text{--}}}
\expandafter\def\csname GW250912_200417_CWBMASSONE\endcsname{\reviewed{\text{--}}}
\expandafter\def\csname GW250917_132154_CWBMASSONE\endcsname{\reviewed{\text{--}}}
\expandafter\def\csname GW250926_021111_CWBMASSONE\endcsname{\reviewed{\text{--}}}
\expandafter\def\csname GW250927_152448_CWBMASSONE\endcsname{\reviewed{\text{--}}}
\expandafter\def\csname GW250927_173041_CWBMASSONE\endcsname{\reviewed{\text{--}}}
\expandafter\def\csname GW250929_002732_CWBMASSONE\endcsname{\reviewed{\text{--}}}
\expandafter\def\csname GW250929_024108_CWBMASSONE\endcsname{\reviewed{\text{--}}}
\expandafter\def\csname GW251006_233717_CWBMASSONE\endcsname{\reviewed{\text{--}}}
\expandafter\def\csname GW251007_073016_CWBMASSONE\endcsname{\reviewed{\text{--}}}
\expandafter\def\csname GW251013_024414_CWBMASSONE\endcsname{\reviewed{\text{--}}}
\expandafter\def\csname GW251014_113323_CWBMASSONE\endcsname{\reviewed{\text{--}}}
\expandafter\def\csname GW251016_125505_CWBMASSONE\endcsname{\reviewed{\text{--}}}
\expandafter\def\csname GW251018_152547_CWBMASSONE\endcsname{\reviewed{\text{--}}}
\expandafter\def\csname GW251021_032215_CWBMASSONE\endcsname{\reviewed{\text{--}}}
\expandafter\def\csname GW251026_211605_CWBMASSONE\endcsname{\reviewed{\text{--}}}
\expandafter\def\csname GW251031_185915_CWBMASSONE\endcsname{\reviewed{\text{--}}}
\expandafter\def\csname GW251103_220526_CWBMASSONE\endcsname{\reviewed{\text{--}}}
\expandafter\def\csname GW251105_125919_CWBMASSONE\endcsname{\reviewed{\text{--}}}
\expandafter\def\csname GW251108_103243_CWBMASSONE\endcsname{\reviewed{\text{--}}}
\expandafter\def\csname GW251108_173726_CWBMASSONE\endcsname{\reviewed{\text{--}}}
\expandafter\def\csname GW251108_191328_CWBMASSONE\endcsname{\reviewed{\text{--}}}
\expandafter\def\csname GW251110_054357_CWBMASSONE\endcsname{\reviewed{\text{--}}}
\expandafter\def\csname GW251116_232221_CWBMASSONE\endcsname{\reviewed{\text{--}}}
\expandafter\def\csname GW251117_213833_CWBMASSONE\endcsname{\reviewed{\text{--}}}

\expandafter\def\csname GW250129_035022_CWBMASSTWO\endcsname{\reviewed{\text{--}}}
\expandafter\def\csname GW250129_170803_CWBMASSTWO\endcsname{\reviewed{\text{--}}}
\expandafter\def\csname GW250131_031041_CWBMASSTWO\endcsname{\reviewed{\text{--}}}
\expandafter\def\csname GW250202_184902_CWBMASSTWO\endcsname{\reviewed{\text{--}}}
\expandafter\def\csname GW250204_052240_CWBMASSTWO\endcsname{\reviewed{\text{--}}}
\expandafter\def\csname GW250204_055259_CWBMASSTWO\endcsname{\reviewed{\text{--}}}
\expandafter\def\csname GW250205_103541_CWBMASSTWO\endcsname{\reviewed{\text{--}}}
\expandafter\def\csname GW250205_215215_CWBMASSTWO\endcsname{\reviewed{\text{--}}}
\expandafter\def\csname GW250206_212530_CWBMASSTWO\endcsname{\reviewed{\text{--}}}
\expandafter\def\csname GW250207_115645_CWBMASSTWO\endcsname{\reviewed{\text{--}}}
\expandafter\def\csname GW250207_160944_CWBMASSTWO\endcsname{\reviewed{\text{--}}}
\expandafter\def\csname GW250208_035106_CWBMASSTWO\endcsname{\reviewed{\text{--}}}
\expandafter\def\csname GW250208_112702_CWBMASSTWO\endcsname{\reviewed{\text{--}}}
\expandafter\def\csname GW250209_211438_CWBMASSTWO\endcsname{\reviewed{\text{--}}}
\expandafter\def\csname GW250210_123213_CWBMASSTWO\endcsname{\reviewed{\text{--}}}
\expandafter\def\csname GW250211_022546_CWBMASSTWO\endcsname{\reviewed{\text{--}}}
\expandafter\def\csname GW250211_043543_CWBMASSTWO\endcsname{\reviewed{\text{--}}}
\expandafter\def\csname GW250213_151127_CWBMASSTWO\endcsname{\reviewed{\text{--}}}
\expandafter\def\csname GW250226_224838_CWBMASSTWO\endcsname{\reviewed{\text{--}}}
\expandafter\def\csname GW250227_001245_CWBMASSTWO\endcsname{\reviewed{\text{--}}}
\expandafter\def\csname GW250228_013839_CWBMASSTWO\endcsname{\reviewed{\text{--}}}
\expandafter\def\csname GW250304_014131_CWBMASSTWO\endcsname{\reviewed{\text{--}}}
\expandafter\def\csname GW250304_062245_CWBMASSTWO\endcsname{\reviewed{\text{--}}}
\expandafter\def\csname GW250313_022623_CWBMASSTWO\endcsname{\reviewed{\text{--}}}
\expandafter\def\csname GW250315_015805_CWBMASSTWO\endcsname{\reviewed{\text{--}}}
\expandafter\def\csname GW250319_062536_CWBMASSTWO\endcsname{\reviewed{\text{--}}}
\expandafter\def\csname GW250319_125814_CWBMASSTWO\endcsname{\reviewed{\text{--}}}
\expandafter\def\csname GW250321_024326_CWBMASSTWO\endcsname{\reviewed{\text{--}}}
\expandafter\def\csname GW250326_015406_CWBMASSTWO\endcsname{\reviewed{\text{--}}}
\expandafter\def\csname GW250327_015331_CWBMASSTWO\endcsname{\reviewed{\text{--}}}
\expandafter\def\csname GW250328_054027_CWBMASSTWO\endcsname{\reviewed{\text{--}}}
\expandafter\def\csname GW250331_013448_CWBMASSTWO\endcsname{\reviewed{\text{--}}}
\expandafter\def\csname GW250619_203353_CWBMASSTWO\endcsname{\reviewed{\text{--}}}
\expandafter\def\csname GW250628_182319_CWBMASSTWO\endcsname{\reviewed{\text{--}}}
\expandafter\def\csname GW250629_055036_CWBMASSTWO\endcsname{\reviewed{\text{--}}}
\expandafter\def\csname GW250629_121304_CWBMASSTWO\endcsname{\reviewed{\text{--}}}
\expandafter\def\csname GW250701_203440_CWBMASSTWO\endcsname{\reviewed{\text{--}}}
\expandafter\def\csname GW250701_231746_CWBMASSTWO\endcsname{\reviewed{\text{--}}}
\expandafter\def\csname GW250702_133200_CWBMASSTWO\endcsname{\reviewed{\text{--}}}
\expandafter\def\csname GW250704_043048_CWBMASSTWO\endcsname{\reviewed{\text{--}}}
\expandafter\def\csname GW250704_132820_CWBMASSTWO\endcsname{\reviewed{\text{--}}}
\expandafter\def\csname GW250705_162956_CWBMASSTWO\endcsname{\reviewed{\text{--}}}
\expandafter\def\csname GW250711_032725_CWBMASSTWO\endcsname{\reviewed{\text{--}}}
\expandafter\def\csname GW250711_064646_CWBMASSTWO\endcsname{\reviewed{\text{--}}}
\expandafter\def\csname GW250712_142532_CWBMASSTWO\endcsname{\reviewed{\text{--}}}
\expandafter\def\csname GW250717_090104_CWBMASSTWO\endcsname{\reviewed{\text{--}}}
\expandafter\def\csname GW250725_040944_CWBMASSTWO\endcsname{\reviewed{\text{--}}}
\expandafter\def\csname GW250725_042050_CWBMASSTWO\endcsname{\reviewed{\text{--}}}
\expandafter\def\csname GW250726_082815_CWBMASSTWO\endcsname{\reviewed{\text{--}}}
\expandafter\def\csname GW250727_180329_CWBMASSTWO\endcsname{\reviewed{\text{--}}}
\expandafter\def\csname GW250727_200148_CWBMASSTWO\endcsname{\reviewed{\text{--}}}
\expandafter\def\csname GW250727_220426_CWBMASSTWO\endcsname{\reviewed{\text{--}}}
\expandafter\def\csname GW250802_202512_CWBMASSTWO\endcsname{\reviewed{\text{--}}}
\expandafter\def\csname GW250802_223937_CWBMASSTWO\endcsname{\reviewed{\text{--}}}
\expandafter\def\csname GW250804_005531_CWBMASSTWO\endcsname{\reviewed{\text{--}}}
\expandafter\def\csname GW250805_134908_CWBMASSTWO\endcsname{\reviewed{\text{--}}}
\expandafter\def\csname GW250806_074831_CWBMASSTWO\endcsname{\reviewed{\text{--}}}
\expandafter\def\csname GW250810_024336_CWBMASSTWO\endcsname{\reviewed{\text{--}}}
\expandafter\def\csname GW250810_091103_CWBMASSTWO\endcsname{\reviewed{\text{--}}}
\expandafter\def\csname GW250810_142357_CWBMASSTWO\endcsname{\reviewed{\text{--}}}
\expandafter\def\csname GW250813_021200_CWBMASSTWO\endcsname{\reviewed{\text{--}}}
\expandafter\def\csname GW250815_155141_CWBMASSTWO\endcsname{\reviewed{\text{--}}}
\expandafter\def\csname GW250816_090243_CWBMASSTWO\endcsname{\reviewed{\text{--}}}
\expandafter\def\csname GW250818_020858_CWBMASSTWO\endcsname{\reviewed{\text{--}}}
\expandafter\def\csname GW250827_012757_CWBMASSTWO\endcsname{\reviewed{\text{--}}}
\expandafter\def\csname GW250827_224940_CWBMASSTWO\endcsname{\reviewed{\text{--}}}
\expandafter\def\csname GW250830_032709_CWBMASSTWO\endcsname{\reviewed{\text{--}}}
\expandafter\def\csname GW250830_102418_CWBMASSTWO\endcsname{\reviewed{\text{--}}}
\expandafter\def\csname GW250901_185941_CWBMASSTWO\endcsname{\reviewed{\text{--}}}
\expandafter\def\csname GW250903_191818_CWBMASSTWO\endcsname{\reviewed{\text{--}}}
\expandafter\def\csname GW250904_033307_CWBMASSTWO\endcsname{\reviewed{\text{--}}}
\expandafter\def\csname GW250904_102208_CWBMASSTWO\endcsname{\reviewed{\text{--}}}
\expandafter\def\csname GW250904_134952_CWBMASSTWO\endcsname{\reviewed{\text{--}}}
\expandafter\def\csname GW250906_122359_CWBMASSTWO\endcsname{\reviewed{\text{--}}}
\expandafter\def\csname GW250908_143428_CWBMASSTWO\endcsname{\reviewed{\text{--}}}
\expandafter\def\csname GW250911_074639_CWBMASSTWO\endcsname{\reviewed{\text{--}}}
\expandafter\def\csname GW250912_064008_CWBMASSTWO\endcsname{\reviewed{\text{--}}}
\expandafter\def\csname GW250912_200417_CWBMASSTWO\endcsname{\reviewed{\text{--}}}
\expandafter\def\csname GW250917_132154_CWBMASSTWO\endcsname{\reviewed{\text{--}}}
\expandafter\def\csname GW250926_021111_CWBMASSTWO\endcsname{\reviewed{\text{--}}}
\expandafter\def\csname GW250927_152448_CWBMASSTWO\endcsname{\reviewed{\text{--}}}
\expandafter\def\csname GW250927_173041_CWBMASSTWO\endcsname{\reviewed{\text{--}}}
\expandafter\def\csname GW250929_002732_CWBMASSTWO\endcsname{\reviewed{\text{--}}}
\expandafter\def\csname GW250929_024108_CWBMASSTWO\endcsname{\reviewed{\text{--}}}
\expandafter\def\csname GW251006_233717_CWBMASSTWO\endcsname{\reviewed{\text{--}}}
\expandafter\def\csname GW251007_073016_CWBMASSTWO\endcsname{\reviewed{\text{--}}}
\expandafter\def\csname GW251013_024414_CWBMASSTWO\endcsname{\reviewed{\text{--}}}
\expandafter\def\csname GW251014_113323_CWBMASSTWO\endcsname{\reviewed{\text{--}}}
\expandafter\def\csname GW251016_125505_CWBMASSTWO\endcsname{\reviewed{\text{--}}}
\expandafter\def\csname GW251018_152547_CWBMASSTWO\endcsname{\reviewed{\text{--}}}
\expandafter\def\csname GW251021_032215_CWBMASSTWO\endcsname{\reviewed{\text{--}}}
\expandafter\def\csname GW251026_211605_CWBMASSTWO\endcsname{\reviewed{\text{--}}}
\expandafter\def\csname GW251031_185915_CWBMASSTWO\endcsname{\reviewed{\text{--}}}
\expandafter\def\csname GW251103_220526_CWBMASSTWO\endcsname{\reviewed{\text{--}}}
\expandafter\def\csname GW251105_125919_CWBMASSTWO\endcsname{\reviewed{\text{--}}}
\expandafter\def\csname GW251108_103243_CWBMASSTWO\endcsname{\reviewed{\text{--}}}
\expandafter\def\csname GW251108_173726_CWBMASSTWO\endcsname{\reviewed{\text{--}}}
\expandafter\def\csname GW251108_191328_CWBMASSTWO\endcsname{\reviewed{\text{--}}}
\expandafter\def\csname GW251110_054357_CWBMASSTWO\endcsname{\reviewed{\text{--}}}
\expandafter\def\csname GW251116_232221_CWBMASSTWO\endcsname{\reviewed{\text{--}}}
\expandafter\def\csname GW251117_213833_CWBMASSTWO\endcsname{\reviewed{\text{--}}}

\expandafter\def\csname GW250129_035022_CWBMASSRATIO\endcsname{\reviewed{\text{--}}}
\expandafter\def\csname GW250129_170803_CWBMASSRATIO\endcsname{\reviewed{\text{--}}}
\expandafter\def\csname GW250131_031041_CWBMASSRATIO\endcsname{\reviewed{\text{--}}}
\expandafter\def\csname GW250202_184902_CWBMASSRATIO\endcsname{\reviewed{\text{--}}}
\expandafter\def\csname GW250204_052240_CWBMASSRATIO\endcsname{\reviewed{\text{--}}}
\expandafter\def\csname GW250204_055259_CWBMASSRATIO\endcsname{\reviewed{\text{--}}}
\expandafter\def\csname GW250205_103541_CWBMASSRATIO\endcsname{\reviewed{\text{--}}}
\expandafter\def\csname GW250205_215215_CWBMASSRATIO\endcsname{\reviewed{\text{--}}}
\expandafter\def\csname GW250206_212530_CWBMASSRATIO\endcsname{\reviewed{\text{--}}}
\expandafter\def\csname GW250207_115645_CWBMASSRATIO\endcsname{\reviewed{\text{--}}}
\expandafter\def\csname GW250207_160944_CWBMASSRATIO\endcsname{\reviewed{\text{--}}}
\expandafter\def\csname GW250208_035106_CWBMASSRATIO\endcsname{\reviewed{\text{--}}}
\expandafter\def\csname GW250208_112702_CWBMASSRATIO\endcsname{\reviewed{\text{--}}}
\expandafter\def\csname GW250209_211438_CWBMASSRATIO\endcsname{\reviewed{\text{--}}}
\expandafter\def\csname GW250210_123213_CWBMASSRATIO\endcsname{\reviewed{\text{--}}}
\expandafter\def\csname GW250211_022546_CWBMASSRATIO\endcsname{\reviewed{\text{--}}}
\expandafter\def\csname GW250211_043543_CWBMASSRATIO\endcsname{\reviewed{\text{--}}}
\expandafter\def\csname GW250213_151127_CWBMASSRATIO\endcsname{\reviewed{\text{--}}}
\expandafter\def\csname GW250226_224838_CWBMASSRATIO\endcsname{\reviewed{\text{--}}}
\expandafter\def\csname GW250227_001245_CWBMASSRATIO\endcsname{\reviewed{\text{--}}}
\expandafter\def\csname GW250228_013839_CWBMASSRATIO\endcsname{\reviewed{\text{--}}}
\expandafter\def\csname GW250304_014131_CWBMASSRATIO\endcsname{\reviewed{\text{--}}}
\expandafter\def\csname GW250304_062245_CWBMASSRATIO\endcsname{\reviewed{\text{--}}}
\expandafter\def\csname GW250313_022623_CWBMASSRATIO\endcsname{\reviewed{\text{--}}}
\expandafter\def\csname GW250315_015805_CWBMASSRATIO\endcsname{\reviewed{\text{--}}}
\expandafter\def\csname GW250319_062536_CWBMASSRATIO\endcsname{\reviewed{\text{--}}}
\expandafter\def\csname GW250319_125814_CWBMASSRATIO\endcsname{\reviewed{\text{--}}}
\expandafter\def\csname GW250321_024326_CWBMASSRATIO\endcsname{\reviewed{\text{--}}}
\expandafter\def\csname GW250326_015406_CWBMASSRATIO\endcsname{\reviewed{\text{--}}}
\expandafter\def\csname GW250327_015331_CWBMASSRATIO\endcsname{\reviewed{\text{--}}}
\expandafter\def\csname GW250328_054027_CWBMASSRATIO\endcsname{\reviewed{\text{--}}}
\expandafter\def\csname GW250331_013448_CWBMASSRATIO\endcsname{\reviewed{\text{--}}}
\expandafter\def\csname GW250619_203353_CWBMASSRATIO\endcsname{\reviewed{\text{--}}}
\expandafter\def\csname GW250628_182319_CWBMASSRATIO\endcsname{\reviewed{\text{--}}}
\expandafter\def\csname GW250629_055036_CWBMASSRATIO\endcsname{\reviewed{\text{--}}}
\expandafter\def\csname GW250629_121304_CWBMASSRATIO\endcsname{\reviewed{\text{--}}}
\expandafter\def\csname GW250701_203440_CWBMASSRATIO\endcsname{\reviewed{\text{--}}}
\expandafter\def\csname GW250701_231746_CWBMASSRATIO\endcsname{\reviewed{\text{--}}}
\expandafter\def\csname GW250702_133200_CWBMASSRATIO\endcsname{\reviewed{\text{--}}}
\expandafter\def\csname GW250704_043048_CWBMASSRATIO\endcsname{\reviewed{\text{--}}}
\expandafter\def\csname GW250704_132820_CWBMASSRATIO\endcsname{\reviewed{\text{--}}}
\expandafter\def\csname GW250705_162956_CWBMASSRATIO\endcsname{\reviewed{\text{--}}}
\expandafter\def\csname GW250711_032725_CWBMASSRATIO\endcsname{\reviewed{\text{--}}}
\expandafter\def\csname GW250711_064646_CWBMASSRATIO\endcsname{\reviewed{\text{--}}}
\expandafter\def\csname GW250712_142532_CWBMASSRATIO\endcsname{\reviewed{\text{--}}}
\expandafter\def\csname GW250717_090104_CWBMASSRATIO\endcsname{\reviewed{\text{--}}}
\expandafter\def\csname GW250725_040944_CWBMASSRATIO\endcsname{\reviewed{\text{--}}}
\expandafter\def\csname GW250725_042050_CWBMASSRATIO\endcsname{\reviewed{\text{--}}}
\expandafter\def\csname GW250726_082815_CWBMASSRATIO\endcsname{\reviewed{\text{--}}}
\expandafter\def\csname GW250727_180329_CWBMASSRATIO\endcsname{\reviewed{\text{--}}}
\expandafter\def\csname GW250727_200148_CWBMASSRATIO\endcsname{\reviewed{\text{--}}}
\expandafter\def\csname GW250727_220426_CWBMASSRATIO\endcsname{\reviewed{\text{--}}}
\expandafter\def\csname GW250802_202512_CWBMASSRATIO\endcsname{\reviewed{\text{--}}}
\expandafter\def\csname GW250802_223937_CWBMASSRATIO\endcsname{\reviewed{\text{--}}}
\expandafter\def\csname GW250804_005531_CWBMASSRATIO\endcsname{\reviewed{\text{--}}}
\expandafter\def\csname GW250805_134908_CWBMASSRATIO\endcsname{\reviewed{\text{--}}}
\expandafter\def\csname GW250806_074831_CWBMASSRATIO\endcsname{\reviewed{\text{--}}}
\expandafter\def\csname GW250810_024336_CWBMASSRATIO\endcsname{\reviewed{\text{--}}}
\expandafter\def\csname GW250810_091103_CWBMASSRATIO\endcsname{\reviewed{\text{--}}}
\expandafter\def\csname GW250810_142357_CWBMASSRATIO\endcsname{\reviewed{\text{--}}}
\expandafter\def\csname GW250813_021200_CWBMASSRATIO\endcsname{\reviewed{\text{--}}}
\expandafter\def\csname GW250815_155141_CWBMASSRATIO\endcsname{\reviewed{\text{--}}}
\expandafter\def\csname GW250816_090243_CWBMASSRATIO\endcsname{\reviewed{\text{--}}}
\expandafter\def\csname GW250818_020858_CWBMASSRATIO\endcsname{\reviewed{\text{--}}}
\expandafter\def\csname GW250827_012757_CWBMASSRATIO\endcsname{\reviewed{\text{--}}}
\expandafter\def\csname GW250827_224940_CWBMASSRATIO\endcsname{\reviewed{\text{--}}}
\expandafter\def\csname GW250830_032709_CWBMASSRATIO\endcsname{\reviewed{\text{--}}}
\expandafter\def\csname GW250830_102418_CWBMASSRATIO\endcsname{\reviewed{\text{--}}}
\expandafter\def\csname GW250901_185941_CWBMASSRATIO\endcsname{\reviewed{\text{--}}}
\expandafter\def\csname GW250903_191818_CWBMASSRATIO\endcsname{\reviewed{\text{--}}}
\expandafter\def\csname GW250904_033307_CWBMASSRATIO\endcsname{\reviewed{\text{--}}}
\expandafter\def\csname GW250904_102208_CWBMASSRATIO\endcsname{\reviewed{\text{--}}}
\expandafter\def\csname GW250904_134952_CWBMASSRATIO\endcsname{\reviewed{\text{--}}}
\expandafter\def\csname GW250906_122359_CWBMASSRATIO\endcsname{\reviewed{\text{--}}}
\expandafter\def\csname GW250908_143428_CWBMASSRATIO\endcsname{\reviewed{\text{--}}}
\expandafter\def\csname GW250911_074639_CWBMASSRATIO\endcsname{\reviewed{\text{--}}}
\expandafter\def\csname GW250912_064008_CWBMASSRATIO\endcsname{\reviewed{\text{--}}}
\expandafter\def\csname GW250912_200417_CWBMASSRATIO\endcsname{\reviewed{\text{--}}}
\expandafter\def\csname GW250917_132154_CWBMASSRATIO\endcsname{\reviewed{\text{--}}}
\expandafter\def\csname GW250926_021111_CWBMASSRATIO\endcsname{\reviewed{\text{--}}}
\expandafter\def\csname GW250927_152448_CWBMASSRATIO\endcsname{\reviewed{\text{--}}}
\expandafter\def\csname GW250927_173041_CWBMASSRATIO\endcsname{\reviewed{\text{--}}}
\expandafter\def\csname GW250929_002732_CWBMASSRATIO\endcsname{\reviewed{\text{--}}}
\expandafter\def\csname GW250929_024108_CWBMASSRATIO\endcsname{\reviewed{\text{--}}}
\expandafter\def\csname GW251006_233717_CWBMASSRATIO\endcsname{\reviewed{\text{--}}}
\expandafter\def\csname GW251007_073016_CWBMASSRATIO\endcsname{\reviewed{\text{--}}}
\expandafter\def\csname GW251013_024414_CWBMASSRATIO\endcsname{\reviewed{\text{--}}}
\expandafter\def\csname GW251014_113323_CWBMASSRATIO\endcsname{\reviewed{\text{--}}}
\expandafter\def\csname GW251016_125505_CWBMASSRATIO\endcsname{\reviewed{\text{--}}}
\expandafter\def\csname GW251018_152547_CWBMASSRATIO\endcsname{\reviewed{\text{--}}}
\expandafter\def\csname GW251021_032215_CWBMASSRATIO\endcsname{\reviewed{\text{--}}}
\expandafter\def\csname GW251026_211605_CWBMASSRATIO\endcsname{\reviewed{\text{--}}}
\expandafter\def\csname GW251031_185915_CWBMASSRATIO\endcsname{\reviewed{\text{--}}}
\expandafter\def\csname GW251103_220526_CWBMASSRATIO\endcsname{\reviewed{\text{--}}}
\expandafter\def\csname GW251105_125919_CWBMASSRATIO\endcsname{\reviewed{\text{--}}}
\expandafter\def\csname GW251108_103243_CWBMASSRATIO\endcsname{\reviewed{\text{--}}}
\expandafter\def\csname GW251108_173726_CWBMASSRATIO\endcsname{\reviewed{\text{--}}}
\expandafter\def\csname GW251108_191328_CWBMASSRATIO\endcsname{\reviewed{\text{--}}}
\expandafter\def\csname GW251110_054357_CWBMASSRATIO\endcsname{\reviewed{\text{--}}}
\expandafter\def\csname GW251116_232221_CWBMASSRATIO\endcsname{\reviewed{\text{--}}}
\expandafter\def\csname GW251117_213833_CWBMASSRATIO\endcsname{\reviewed{\text{--}}}

\expandafter\def\csname GW250129_035022_CWBCHIRPMASS\endcsname{\reviewed{47.19}}
\expandafter\def\csname GW250129_170803_CWBCHIRPMASS\endcsname{\reviewed{\text{--}}}
\expandafter\def\csname GW250131_031041_CWBCHIRPMASS\endcsname{\reviewed{\text{--}}}
\expandafter\def\csname GW250202_184902_CWBCHIRPMASS\endcsname{\reviewed{\text{--}}}
\expandafter\def\csname GW250204_052240_CWBCHIRPMASS\endcsname{\reviewed{\text{--}}}
\expandafter\def\csname GW250204_055259_CWBCHIRPMASS\endcsname{\reviewed{27.84}}
\expandafter\def\csname GW250205_103541_CWBCHIRPMASS\endcsname{\reviewed{13.40}}
\expandafter\def\csname GW250205_215215_CWBCHIRPMASS\endcsname{\reviewed{18.85}}
\expandafter\def\csname GW250206_212530_CWBCHIRPMASS\endcsname{\reviewed{\text{--}}}
\expandafter\def\csname GW250207_115645_CWBCHIRPMASS\endcsname{\reviewed{\text{--}}}
\expandafter\def\csname GW250207_160944_CWBCHIRPMASS\endcsname{\reviewed{31.83}}
\expandafter\def\csname GW250208_035106_CWBCHIRPMASS\endcsname{\reviewed{\text{--}}}
\expandafter\def\csname GW250208_112702_CWBCHIRPMASS\endcsname{\reviewed{66.93}}
\expandafter\def\csname GW250209_211438_CWBCHIRPMASS\endcsname{\reviewed{\text{--}}}
\expandafter\def\csname GW250210_123213_CWBCHIRPMASS\endcsname{\reviewed{\text{--}}}
\expandafter\def\csname GW250211_022546_CWBCHIRPMASS\endcsname{\reviewed{15.09}}
\expandafter\def\csname GW250211_043543_CWBCHIRPMASS\endcsname{\reviewed{40.19}}
\expandafter\def\csname GW250213_151127_CWBCHIRPMASS\endcsname{\reviewed{\text{--}}}
\expandafter\def\csname GW250226_224838_CWBCHIRPMASS\endcsname{\reviewed{35.54}}
\expandafter\def\csname GW250227_001245_CWBCHIRPMASS\endcsname{\reviewed{\text{--}}}
\expandafter\def\csname GW250228_013839_CWBCHIRPMASS\endcsname{\reviewed{\text{--}}}
\expandafter\def\csname GW250304_014131_CWBCHIRPMASS\endcsname{\reviewed{\text{--}}}
\expandafter\def\csname GW250304_062245_CWBCHIRPMASS\endcsname{\reviewed{\text{--}}}
\expandafter\def\csname GW250313_022623_CWBCHIRPMASS\endcsname{\reviewed{\text{--}}}
\expandafter\def\csname GW250315_015805_CWBCHIRPMASS\endcsname{\reviewed{\text{--}}}
\expandafter\def\csname GW250319_062536_CWBCHIRPMASS\endcsname{\reviewed{\text{--}}}
\expandafter\def\csname GW250319_125814_CWBCHIRPMASS\endcsname{\reviewed{\text{--}}}
\expandafter\def\csname GW250321_024326_CWBCHIRPMASS\endcsname{\reviewed{47.69}}
\expandafter\def\csname GW250326_015406_CWBCHIRPMASS\endcsname{\reviewed{34.06}}
\expandafter\def\csname GW250327_015331_CWBCHIRPMASS\endcsname{\reviewed{\text{--}}}
\expandafter\def\csname GW250328_054027_CWBCHIRPMASS\endcsname{\reviewed{9.61}}
\expandafter\def\csname GW250331_013448_CWBCHIRPMASS\endcsname{\reviewed{24.90}}
\expandafter\def\csname GW250619_203353_CWBCHIRPMASS\endcsname{\reviewed{\text{--}}}
\expandafter\def\csname GW250628_182319_CWBCHIRPMASS\endcsname{\reviewed{11.30}}
\expandafter\def\csname GW250629_055036_CWBCHIRPMASS\endcsname{\reviewed{53.37}}
\expandafter\def\csname GW250629_121304_CWBCHIRPMASS\endcsname{\reviewed{54.49}}
\expandafter\def\csname GW250701_203440_CWBCHIRPMASS\endcsname{\reviewed{\text{--}}}
\expandafter\def\csname GW250701_231746_CWBCHIRPMASS\endcsname{\reviewed{\text{--}}}
\expandafter\def\csname GW250702_133200_CWBCHIRPMASS\endcsname{\reviewed{48.51}}
\expandafter\def\csname GW250704_043048_CWBCHIRPMASS\endcsname{\reviewed{10.10}}
\expandafter\def\csname GW250704_132820_CWBCHIRPMASS\endcsname{\reviewed{30.33}}
\expandafter\def\csname GW250705_162956_CWBCHIRPMASS\endcsname{\reviewed{\text{--}}}
\expandafter\def\csname GW250711_032725_CWBCHIRPMASS\endcsname{\reviewed{30.70}}
\expandafter\def\csname GW250711_064646_CWBCHIRPMASS\endcsname{\reviewed{28.33}}
\expandafter\def\csname GW250712_142532_CWBCHIRPMASS\endcsname{\reviewed{31.21}}
\expandafter\def\csname GW250717_090104_CWBCHIRPMASS\endcsname{\reviewed{23.35}}
\expandafter\def\csname GW250725_040944_CWBCHIRPMASS\endcsname{\reviewed{\text{--}}}
\expandafter\def\csname GW250725_042050_CWBCHIRPMASS\endcsname{\reviewed{20.96}}
\expandafter\def\csname GW250726_082815_CWBCHIRPMASS\endcsname{\reviewed{40.71}}
\expandafter\def\csname GW250727_180329_CWBCHIRPMASS\endcsname{\reviewed{38.55}}
\expandafter\def\csname GW250727_200148_CWBCHIRPMASS\endcsname{\reviewed{36.24}}
\expandafter\def\csname GW250727_220426_CWBCHIRPMASS\endcsname{\reviewed{32.45}}
\expandafter\def\csname GW250802_202512_CWBCHIRPMASS\endcsname{\reviewed{36.74}}
\expandafter\def\csname GW250802_223937_CWBCHIRPMASS\endcsname{\reviewed{\text{--}}}
\expandafter\def\csname GW250804_005531_CWBCHIRPMASS\endcsname{\reviewed{\text{--}}}
\expandafter\def\csname GW250805_134908_CWBCHIRPMASS\endcsname{\reviewed{\text{--}}}
\expandafter\def\csname GW250806_074831_CWBCHIRPMASS\endcsname{\reviewed{\text{--}}}
\expandafter\def\csname GW250810_024336_CWBCHIRPMASS\endcsname{\reviewed{\text{--}}}
\expandafter\def\csname GW250810_091103_CWBCHIRPMASS\endcsname{\reviewed{\text{--}}}
\expandafter\def\csname GW250810_142357_CWBCHIRPMASS\endcsname{\reviewed{\text{--}}}
\expandafter\def\csname GW250813_021200_CWBCHIRPMASS\endcsname{\reviewed{32.32}}
\expandafter\def\csname GW250815_155141_CWBCHIRPMASS\endcsname{\reviewed{71.34}}
\expandafter\def\csname GW250816_090243_CWBCHIRPMASS\endcsname{\reviewed{\text{--}}}
\expandafter\def\csname GW250818_020858_CWBCHIRPMASS\endcsname{\reviewed{\text{--}}}
\expandafter\def\csname GW250827_012757_CWBCHIRPMASS\endcsname{\reviewed{44.52}}
\expandafter\def\csname GW250827_224940_CWBCHIRPMASS\endcsname{\reviewed{\text{--}}}
\expandafter\def\csname GW250830_032709_CWBCHIRPMASS\endcsname{\reviewed{48.81}}
\expandafter\def\csname GW250830_102418_CWBCHIRPMASS\endcsname{\reviewed{9.55}}
\expandafter\def\csname GW250901_185941_CWBCHIRPMASS\endcsname{\reviewed{27.46}}
\expandafter\def\csname GW250903_191818_CWBCHIRPMASS\endcsname{\reviewed{\text{--}}}
\expandafter\def\csname GW250904_033307_CWBCHIRPMASS\endcsname{\reviewed{33.21}}
\expandafter\def\csname GW250904_102208_CWBCHIRPMASS\endcsname{\reviewed{32.02}}
\expandafter\def\csname GW250904_134952_CWBCHIRPMASS\endcsname{\reviewed{29.32}}
\expandafter\def\csname GW250906_122359_CWBCHIRPMASS\endcsname{\reviewed{13.76}}
\expandafter\def\csname GW250908_143428_CWBCHIRPMASS\endcsname{\reviewed{\text{--}}}
\expandafter\def\csname GW250911_074639_CWBCHIRPMASS\endcsname{\reviewed{\text{--}}}
\expandafter\def\csname GW250912_064008_CWBCHIRPMASS\endcsname{\reviewed{\text{--}}}
\expandafter\def\csname GW250912_200417_CWBCHIRPMASS\endcsname{\reviewed{\text{--}}}
\expandafter\def\csname GW250917_132154_CWBCHIRPMASS\endcsname{\reviewed{\text{--}}}
\expandafter\def\csname GW250926_021111_CWBCHIRPMASS\endcsname{\reviewed{\text{--}}}
\expandafter\def\csname GW250927_152448_CWBCHIRPMASS\endcsname{\reviewed{25.68}}
\expandafter\def\csname GW250927_173041_CWBCHIRPMASS\endcsname{\reviewed{\text{--}}}
\expandafter\def\csname GW250929_002732_CWBCHIRPMASS\endcsname{\reviewed{30.46}}
\expandafter\def\csname GW250929_024108_CWBCHIRPMASS\endcsname{\reviewed{48.78}}
\expandafter\def\csname GW251006_233717_CWBCHIRPMASS\endcsname{\reviewed{13.58}}
\expandafter\def\csname GW251007_073016_CWBCHIRPMASS\endcsname{\reviewed{\text{--}}}
\expandafter\def\csname GW251013_024414_CWBCHIRPMASS\endcsname{\reviewed{34.91}}
\expandafter\def\csname GW251014_113323_CWBCHIRPMASS\endcsname{\reviewed{14.97}}
\expandafter\def\csname GW251016_125505_CWBCHIRPMASS\endcsname{\reviewed{\text{--}}}
\expandafter\def\csname GW251018_152547_CWBCHIRPMASS\endcsname{\reviewed{49.06}}
\expandafter\def\csname GW251021_032215_CWBCHIRPMASS\endcsname{\reviewed{39.50}}
\expandafter\def\csname GW251026_211605_CWBCHIRPMASS\endcsname{\reviewed{12.58}}
\expandafter\def\csname GW251031_185915_CWBCHIRPMASS\endcsname{\reviewed{29.01}}
\expandafter\def\csname GW251103_220526_CWBCHIRPMASS\endcsname{\reviewed{30.31}}
\expandafter\def\csname GW251105_125919_CWBCHIRPMASS\endcsname{\reviewed{39.28}}
\expandafter\def\csname GW251108_103243_CWBCHIRPMASS\endcsname{\reviewed{\text{--}}}
\expandafter\def\csname GW251108_173726_CWBCHIRPMASS\endcsname{\reviewed{46.32}}
\expandafter\def\csname GW251108_191328_CWBCHIRPMASS\endcsname{\reviewed{26.08}}
\expandafter\def\csname GW251110_054357_CWBCHIRPMASS\endcsname{\reviewed{35.51}}
\expandafter\def\csname GW251116_232221_CWBCHIRPMASS\endcsname{\reviewed{44.97}}
\expandafter\def\csname GW251117_213833_CWBCHIRPMASS\endcsname{\reviewed{46.61}}

\expandafter\def\csname GW250129_035022_GSTLALMASSONE\endcsname{\reviewed{149.27}}
\expandafter\def\csname GW250129_170803_GSTLALMASSONE\endcsname{\reviewed{249.73}}
\expandafter\def\csname GW250131_031041_GSTLALMASSONE\endcsname{\reviewed{30.50}}
\expandafter\def\csname GW250202_184902_GSTLALMASSONE\endcsname{\reviewed{64.71}}
\expandafter\def\csname GW250204_052240_GSTLALMASSONE\endcsname{\reviewed{106.85}}
\expandafter\def\csname GW250204_055259_GSTLALMASSONE\endcsname{\reviewed{28.05}}
\expandafter\def\csname GW250205_103541_GSTLALMASSONE\endcsname{\reviewed{12.16}}
\expandafter\def\csname GW250205_215215_GSTLALMASSONE\endcsname{\reviewed{36.05}}
\expandafter\def\csname GW250206_212530_GSTLALMASSONE\endcsname{\reviewed{3.14}}
\expandafter\def\csname GW250207_115645_GSTLALMASSONE\endcsname{\reviewed{33.15}}
\expandafter\def\csname GW250207_160944_GSTLALMASSONE\endcsname{\reviewed{64.71}}
\expandafter\def\csname GW250208_035106_GSTLALMASSONE\endcsname{\reviewed{76.48}}
\expandafter\def\csname GW250208_112702_GSTLALMASSONE\endcsname{\reviewed{149.27}}
\expandafter\def\csname GW250209_211438_GSTLALMASSONE\endcsname{\reviewed{42.60}}
\expandafter\def\csname GW250210_123213_GSTLALMASSONE\endcsname{\reviewed{230.69}}
\expandafter\def\csname GW250211_022546_GSTLALMASSONE\endcsname{\reviewed{12.16}}
\expandafter\def\csname GW250211_043543_GSTLALMASSONE\endcsname{\reviewed{39.19}}
\expandafter\def\csname GW250213_151127_GSTLALMASSONE\endcsname{\reviewed{13.22}}
\expandafter\def\csname GW250226_224838_GSTLALMASSONE\endcsname{\reviewed{54.75}}
\expandafter\def\csname GW250227_001245_GSTLALMASSONE\endcsname{\reviewed{46.32}}
\expandafter\def\csname GW250228_013839_GSTLALMASSONE\endcsname{\reviewed{46.32}}
\expandafter\def\csname GW250304_014131_GSTLALMASSONE\endcsname{\reviewed{36.05}}
\expandafter\def\csname GW250304_062245_GSTLALMASSONE\endcsname{\reviewed{36.05}}
\expandafter\def\csname GW250313_022623_GSTLALMASSONE\endcsname{\reviewed{28.05}}
\expandafter\def\csname GW250315_015805_GSTLALMASSONE\endcsname{\reviewed{94.26}}
\expandafter\def\csname GW250319_062536_GSTLALMASSONE\endcsname{\reviewed{98.28}}
\expandafter\def\csname GW250319_125814_GSTLALMASSONE\endcsname{\reviewed{42.60}}
\expandafter\def\csname GW250321_024326_GSTLALMASSONE\endcsname{\reviewed{183.96}}
\expandafter\def\csname GW250326_015406_GSTLALMASSONE\endcsname{\reviewed{59.52}}
\expandafter\def\csname GW250327_015331_GSTLALMASSONE\endcsname{\reviewed{21.83}}
\expandafter\def\csname GW250328_054027_GSTLALMASSONE\endcsname{\reviewed{14.37}}
\expandafter\def\csname GW250331_013448_GSTLALMASSONE\endcsname{\reviewed{30.50}}
\expandafter\def\csname GW250619_203353_GSTLALMASSONE\endcsname{\reviewed{183.96}}
\expandafter\def\csname GW250628_182319_GSTLALMASSONE\endcsname{\reviewed{16.99}}
\expandafter\def\csname GW250629_055036_GSTLALMASSONE\endcsname{\reviewed{131.68}}
\expandafter\def\csname GW250629_121304_GSTLALMASSONE\endcsname{\reviewed{134.46}}
\expandafter\def\csname GW250701_203440_GSTLALMASSONE\endcsname{\reviewed{40.86}}
\expandafter\def\csname GW250701_231746_GSTLALMASSONE\endcsname{\reviewed{50.36}}
\expandafter\def\csname GW250702_133200_GSTLALMASSONE\endcsname{\reviewed{40.86}}
\expandafter\def\csname GW250704_043048_GSTLALMASSONE\endcsname{\reviewed{10.51}}
\expandafter\def\csname GW250704_132820_GSTLALMASSONE\endcsname{\reviewed{131.68}}
\expandafter\def\csname GW250705_162956_GSTLALMASSONE\endcsname{\reviewed{20.08}}
\expandafter\def\csname GW250711_032725_GSTLALMASSONE\endcsname{\reviewed{111.41}}
\expandafter\def\csname GW250711_064646_GSTLALMASSONE\endcsname{\reviewed{\text{--}}}
\expandafter\def\csname GW250712_142532_GSTLALMASSONE\endcsname{\reviewed{64.71}}
\expandafter\def\csname GW250717_090104_GSTLALMASSONE\endcsname{\reviewed{59.52}}
\expandafter\def\csname GW250725_040944_GSTLALMASSONE\endcsname{\reviewed{33.15}}
\expandafter\def\csname GW250725_042050_GSTLALMASSONE\endcsname{\reviewed{59.52}}
\expandafter\def\csname GW250726_082815_GSTLALMASSONE\endcsname{\reviewed{90.40}}
\expandafter\def\csname GW250727_180329_GSTLALMASSONE\endcsname{\reviewed{54.75}}
\expandafter\def\csname GW250727_200148_GSTLALMASSONE\endcsname{\reviewed{54.75}}
\expandafter\def\csname GW250727_220426_GSTLALMASSONE\endcsname{\reviewed{83.15}}
\expandafter\def\csname GW250802_202512_GSTLALMASSONE\endcsname{\reviewed{83.15}}
\expandafter\def\csname GW250802_223937_GSTLALMASSONE\endcsname{\reviewed{90.40}}
\expandafter\def\csname GW250804_005531_GSTLALMASSONE\endcsname{\reviewed{\text{--}}}
\expandafter\def\csname GW250805_134908_GSTLALMASSONE\endcsname{\reviewed{\text{--}}}
\expandafter\def\csname GW250806_074831_GSTLALMASSONE\endcsname{\reviewed{76.48}}
\expandafter\def\csname GW250810_024336_GSTLALMASSONE\endcsname{\reviewed{54.75}}
\expandafter\def\csname GW250810_091103_GSTLALMASSONE\endcsname{\reviewed{\text{--}}}
\expandafter\def\csname GW250810_142357_GSTLALMASSONE\endcsname{\reviewed{12.16}}
\expandafter\def\csname GW250813_021200_GSTLALMASSONE\endcsname{\reviewed{40.86}}
\expandafter\def\csname GW250815_155141_GSTLALMASSONE\endcsname{\reviewed{116.16}}
\expandafter\def\csname GW250816_090243_GSTLALMASSONE\endcsname{\reviewed{\text{--}}}
\expandafter\def\csname GW250818_020858_GSTLALMASSONE\endcsname{\reviewed{18.47}}
\expandafter\def\csname GW250827_012757_GSTLALMASSONE\endcsname{\reviewed{50.36}}
\expandafter\def\csname GW250827_224940_GSTLALMASSONE\endcsname{\reviewed{16.99}}
\expandafter\def\csname GW250830_032709_GSTLALMASSONE\endcsname{\reviewed{116.16}}
\expandafter\def\csname GW250830_102418_GSTLALMASSONE\endcsname{\reviewed{12.42}}
\expandafter\def\csname GW250901_185941_GSTLALMASSONE\endcsname{\reviewed{30.50}}
\expandafter\def\csname GW250903_191818_GSTLALMASSONE\endcsname{\reviewed{28.05}}
\expandafter\def\csname GW250904_033307_GSTLALMASSONE\endcsname{\reviewed{40.86}}
\expandafter\def\csname GW250904_102208_GSTLALMASSONE\endcsname{\reviewed{48.29}}
\expandafter\def\csname GW250904_134952_GSTLALMASSONE\endcsname{\reviewed{28.05}}
\expandafter\def\csname GW250906_122359_GSTLALMASSONE\endcsname{\reviewed{10.51}}
\expandafter\def\csname GW250908_143428_GSTLALMASSONE\endcsname{\reviewed{18.47}}
\expandafter\def\csname GW250911_074639_GSTLALMASSONE\endcsname{\reviewed{15.63}}
\expandafter\def\csname GW250912_064008_GSTLALMASSONE\endcsname{\reviewed{98.28}}
\expandafter\def\csname GW250912_200417_GSTLALMASSONE\endcsname{\reviewed{64.71}}
\expandafter\def\csname GW250917_132154_GSTLALMASSONE\endcsname{\reviewed{16.99}}
\expandafter\def\csname GW250926_021111_GSTLALMASSONE\endcsname{\reviewed{67.47}}
\expandafter\def\csname GW250927_152448_GSTLALMASSONE\endcsname{\reviewed{106.85}}
\expandafter\def\csname GW250927_173041_GSTLALMASSONE\endcsname{\reviewed{54.75}}
\expandafter\def\csname GW250929_002732_GSTLALMASSONE\endcsname{\reviewed{54.75}}
\expandafter\def\csname GW250929_024108_GSTLALMASSONE\endcsname{\reviewed{70.35}}
\expandafter\def\csname GW251006_233717_GSTLALMASSONE\endcsname{\reviewed{\text{--}}}
\expandafter\def\csname GW251007_073016_GSTLALMASSONE\endcsname{\reviewed{\text{--}}}
\expandafter\def\csname GW251013_024414_GSTLALMASSONE\endcsname{\reviewed{90.40}}
\expandafter\def\csname GW251014_113323_GSTLALMASSONE\endcsname{\reviewed{21.83}}
\expandafter\def\csname GW251016_125505_GSTLALMASSONE\endcsname{\reviewed{191.81}}
\expandafter\def\csname GW251018_152547_GSTLALMASSONE\endcsname{\reviewed{116.16}}
\expandafter\def\csname GW251021_032215_GSTLALMASSONE\endcsname{\reviewed{137.30}}
\expandafter\def\csname GW251026_211605_GSTLALMASSONE\endcsname{\reviewed{14.37}}
\expandafter\def\csname GW251031_185915_GSTLALMASSONE\endcsname{\reviewed{98.28}}
\expandafter\def\csname GW251103_220526_GSTLALMASSONE\endcsname{\reviewed{46.32}}
\expandafter\def\csname GW251105_125919_GSTLALMASSONE\endcsname{\reviewed{64.71}}
\expandafter\def\csname GW251108_103243_GSTLALMASSONE\endcsname{\reviewed{18.47}}
\expandafter\def\csname GW251108_173726_GSTLALMASSONE\endcsname{\reviewed{59.52}}
\expandafter\def\csname GW251108_191328_GSTLALMASSONE\endcsname{\reviewed{59.52}}
\expandafter\def\csname GW251110_054357_GSTLALMASSONE\endcsname{\reviewed{33.15}}
\expandafter\def\csname GW251116_232221_GSTLALMASSONE\endcsname{\reviewed{46.32}}
\expandafter\def\csname GW251117_213833_GSTLALMASSONE\endcsname{\reviewed{64.71}}

\expandafter\def\csname GW250129_035022_GSTLALMASSTWO\endcsname{\reviewed{131.68}}
\expandafter\def\csname GW250129_170803_GSTLALMASSTWO\endcsname{\reviewed{130.54}}
\expandafter\def\csname GW250131_031041_GSTLALMASSTWO\endcsname{\reviewed{29.25}}
\expandafter\def\csname GW250202_184902_GSTLALMASSTWO\endcsname{\reviewed{57.08}}
\expandafter\def\csname GW250204_052240_GSTLALMASSTWO\endcsname{\reviewed{40.86}}
\expandafter\def\csname GW250204_055259_GSTLALMASSTWO\endcsname{\reviewed{29.25}}
\expandafter\def\csname GW250205_103541_GSTLALMASSTWO\endcsname{\reviewed{11.18}}
\expandafter\def\csname GW250205_215215_GSTLALMASSTWO\endcsname{\reviewed{34.57}}
\expandafter\def\csname GW250206_212530_GSTLALMASSTWO\endcsname{\reviewed{1.69}}
\expandafter\def\csname GW250207_115645_GSTLALMASSTWO\endcsname{\reviewed{34.57}}
\expandafter\def\csname GW250207_160944_GSTLALMASSTWO\endcsname{\reviewed{67.47}}
\expandafter\def\csname GW250208_035106_GSTLALMASSTWO\endcsname{\reviewed{57.08}}
\expandafter\def\csname GW250208_112702_GSTLALMASSTWO\endcsname{\reviewed{131.68}}
\expandafter\def\csname GW250209_211438_GSTLALMASSTWO\endcsname{\reviewed{40.86}}
\expandafter\def\csname GW250210_123213_GSTLALMASSTWO\endcsname{\reviewed{218.21}}
\expandafter\def\csname GW250211_022546_GSTLALMASSTWO\endcsname{\reviewed{13.22}}
\expandafter\def\csname GW250211_043543_GSTLALMASSTWO\endcsname{\reviewed{40.86}}
\expandafter\def\csname GW250213_151127_GSTLALMASSTWO\endcsname{\reviewed{9.66}}
\expandafter\def\csname GW250226_224838_GSTLALMASSTWO\endcsname{\reviewed{48.29}}
\expandafter\def\csname GW250227_001245_GSTLALMASSTWO\endcsname{\reviewed{40.86}}
\expandafter\def\csname GW250228_013839_GSTLALMASSTWO\endcsname{\reviewed{40.86}}
\expandafter\def\csname GW250304_014131_GSTLALMASSTWO\endcsname{\reviewed{13.22}}
\expandafter\def\csname GW250304_062245_GSTLALMASSTWO\endcsname{\reviewed{9.46}}
\expandafter\def\csname GW250313_022623_GSTLALMASSTWO\endcsname{\reviewed{25.80}}
\expandafter\def\csname GW250315_015805_GSTLALMASSTWO\endcsname{\reviewed{106.85}}
\expandafter\def\csname GW250319_062536_GSTLALMASSTWO\endcsname{\reviewed{57.08}}
\expandafter\def\csname GW250319_125814_GSTLALMASSTWO\endcsname{\reviewed{40.86}}
\expandafter\def\csname GW250321_024326_GSTLALMASSTWO\endcsname{\reviewed{149.27}}
\expandafter\def\csname GW250326_015406_GSTLALMASSTWO\endcsname{\reviewed{57.08}}
\expandafter\def\csname GW250327_015331_GSTLALMASSTWO\endcsname{\reviewed{9.46}}
\expandafter\def\csname GW250328_054027_GSTLALMASSTWO\endcsname{\reviewed{7.52}}
\expandafter\def\csname GW250331_013448_GSTLALMASSTWO\endcsname{\reviewed{20.08}}
\expandafter\def\csname GW250619_203353_GSTLALMASSTWO\endcsname{\reviewed{149.27}}
\expandafter\def\csname GW250628_182319_GSTLALMASSTWO\endcsname{\reviewed{8.70}}
\expandafter\def\csname GW250629_055036_GSTLALMASSTWO\endcsname{\reviewed{126.29}}
\expandafter\def\csname GW250629_121304_GSTLALMASSTWO\endcsname{\reviewed{22.76}}
\expandafter\def\csname GW250701_203440_GSTLALMASSTWO\endcsname{\reviewed{28.05}}
\expandafter\def\csname GW250701_231746_GSTLALMASSTWO\endcsname{\reviewed{14.99}}
\expandafter\def\csname GW250702_133200_GSTLALMASSTWO\endcsname{\reviewed{46.32}}
\expandafter\def\csname GW250704_043048_GSTLALMASSTWO\endcsname{\reviewed{10.29}}
\expandafter\def\csname GW250704_132820_GSTLALMASSTWO\endcsname{\reviewed{126.29}}
\expandafter\def\csname GW250705_162956_GSTLALMASSTWO\endcsname{\reviewed{11.18}}
\expandafter\def\csname GW250711_032725_GSTLALMASSTWO\endcsname{\reviewed{126.29}}
\expandafter\def\csname GW250711_064646_GSTLALMASSTWO\endcsname{\reviewed{\text{--}}}
\expandafter\def\csname GW250712_142532_GSTLALMASSTWO\endcsname{\reviewed{29.25}}
\expandafter\def\csname GW250717_090104_GSTLALMASSTWO\endcsname{\reviewed{67.47}}
\expandafter\def\csname GW250725_040944_GSTLALMASSTWO\endcsname{\reviewed{9.46}}
\expandafter\def\csname GW250725_042050_GSTLALMASSTWO\endcsname{\reviewed{14.99}}
\expandafter\def\csname GW250726_082815_GSTLALMASSTWO\endcsname{\reviewed{48.29}}
\expandafter\def\csname GW250727_180329_GSTLALMASSTWO\endcsname{\reviewed{24.75}}
\expandafter\def\csname GW250727_200148_GSTLALMASSTWO\endcsname{\reviewed{34.57}}
\expandafter\def\csname GW250727_220426_GSTLALMASSTWO\endcsname{\reviewed{48.29}}
\expandafter\def\csname GW250802_202512_GSTLALMASSTWO\endcsname{\reviewed{20.94}}
\expandafter\def\csname GW250802_223937_GSTLALMASSTWO\endcsname{\reviewed{94.26}}
\expandafter\def\csname GW250804_005531_GSTLALMASSTWO\endcsname{\reviewed{\text{--}}}
\expandafter\def\csname GW250805_134908_GSTLALMASSTWO\endcsname{\reviewed{\text{--}}}
\expandafter\def\csname GW250806_074831_GSTLALMASSTWO\endcsname{\reviewed{20.94}}
\expandafter\def\csname GW250810_024336_GSTLALMASSTWO\endcsname{\reviewed{40.86}}
\expandafter\def\csname GW250810_091103_GSTLALMASSTWO\endcsname{\reviewed{\text{--}}}
\expandafter\def\csname GW250810_142357_GSTLALMASSTWO\endcsname{\reviewed{8.18}}
\expandafter\def\csname GW250813_021200_GSTLALMASSTWO\endcsname{\reviewed{30.50}}
\expandafter\def\csname GW250815_155141_GSTLALMASSTWO\endcsname{\reviewed{116.16}}
\expandafter\def\csname GW250816_090243_GSTLALMASSTWO\endcsname{\reviewed{\text{--}}}
\expandafter\def\csname GW250818_020858_GSTLALMASSTWO\endcsname{\reviewed{13.22}}
\expandafter\def\csname GW250827_012757_GSTLALMASSTWO\endcsname{\reviewed{34.57}}
\expandafter\def\csname GW250827_224940_GSTLALMASSTWO\endcsname{\reviewed{12.16}}
\expandafter\def\csname GW250830_032709_GSTLALMASSTWO\endcsname{\reviewed{67.47}}
\expandafter\def\csname GW250830_102418_GSTLALMASSTWO\endcsname{\reviewed{8.01}}
\expandafter\def\csname GW250901_185941_GSTLALMASSTWO\endcsname{\reviewed{21.83}}
\expandafter\def\csname GW250903_191818_GSTLALMASSTWO\endcsname{\reviewed{23.73}}
\expandafter\def\csname GW250904_033307_GSTLALMASSTWO\endcsname{\reviewed{39.19}}
\expandafter\def\csname GW250904_102208_GSTLALMASSTWO\endcsname{\reviewed{54.75}}
\expandafter\def\csname GW250904_134952_GSTLALMASSTWO\endcsname{\reviewed{29.25}}
\expandafter\def\csname GW250906_122359_GSTLALMASSTWO\endcsname{\reviewed{11.18}}
\expandafter\def\csname GW250908_143428_GSTLALMASSTWO\endcsname{\reviewed{13.22}}
\expandafter\def\csname GW250911_074639_GSTLALMASSTWO\endcsname{\reviewed{8.18}}
\expandafter\def\csname GW250912_064008_GSTLALMASSTWO\endcsname{\reviewed{94.26}}
\expandafter\def\csname GW250912_200417_GSTLALMASSTWO\endcsname{\reviewed{29.25}}
\expandafter\def\csname GW250917_132154_GSTLALMASSTWO\endcsname{\reviewed{7.21}}
\expandafter\def\csname GW250926_021111_GSTLALMASSTWO\endcsname{\reviewed{59.52}}
\expandafter\def\csname GW250927_152448_GSTLALMASSTWO\endcsname{\reviewed{79.75}}
\expandafter\def\csname GW250927_173041_GSTLALMASSTWO\endcsname{\reviewed{40.86}}
\expandafter\def\csname GW250929_002732_GSTLALMASSTWO\endcsname{\reviewed{34.57}}
\expandafter\def\csname GW250929_024108_GSTLALMASSTWO\endcsname{\reviewed{48.29}}
\expandafter\def\csname GW251006_233717_GSTLALMASSTWO\endcsname{\reviewed{\text{--}}}
\expandafter\def\csname GW251007_073016_GSTLALMASSTWO\endcsname{\reviewed{\text{--}}}
\expandafter\def\csname GW251013_024414_GSTLALMASSTWO\endcsname{\reviewed{94.26}}
\expandafter\def\csname GW251014_113323_GSTLALMASSTWO\endcsname{\reviewed{10.29}}
\expandafter\def\csname GW251016_125505_GSTLALMASSTWO\endcsname{\reviewed{131.68}}
\expandafter\def\csname GW251018_152547_GSTLALMASSTWO\endcsname{\reviewed{94.26}}
\expandafter\def\csname GW251021_032215_GSTLALMASSTWO\endcsname{\reviewed{79.75}}
\expandafter\def\csname GW251026_211605_GSTLALMASSTWO\endcsname{\reviewed{10.29}}
\expandafter\def\csname GW251031_185915_GSTLALMASSTWO\endcsname{\reviewed{57.08}}
\expandafter\def\csname GW251103_220526_GSTLALMASSTWO\endcsname{\reviewed{14.99}}
\expandafter\def\csname GW251105_125919_GSTLALMASSTWO\endcsname{\reviewed{34.57}}
\expandafter\def\csname GW251108_103243_GSTLALMASSTWO\endcsname{\reviewed{8.01}}
\expandafter\def\csname GW251108_173726_GSTLALMASSTWO\endcsname{\reviewed{64.71}}
\expandafter\def\csname GW251108_191328_GSTLALMASSTWO\endcsname{\reviewed{29.25}}
\expandafter\def\csname GW251110_054357_GSTLALMASSTWO\endcsname{\reviewed{34.57}}
\expandafter\def\csname GW251116_232221_GSTLALMASSTWO\endcsname{\reviewed{40.86}}
\expandafter\def\csname GW251117_213833_GSTLALMASSTWO\endcsname{\reviewed{34.57}}

\expandafter\def\csname GW250129_035022_GSTLALMASSRATIO\endcsname{\reviewed{0.88}}
\expandafter\def\csname GW250129_170803_GSTLALMASSRATIO\endcsname{\reviewed{0.52}}
\expandafter\def\csname GW250131_031041_GSTLALMASSRATIO\endcsname{\reviewed{0.96}}
\expandafter\def\csname GW250202_184902_GSTLALMASSRATIO\endcsname{\reviewed{0.88}}
\expandafter\def\csname GW250204_052240_GSTLALMASSRATIO\endcsname{\reviewed{0.38}}
\expandafter\def\csname GW250204_055259_GSTLALMASSRATIO\endcsname{\reviewed{1.04}}
\expandafter\def\csname GW250205_103541_GSTLALMASSRATIO\endcsname{\reviewed{0.92}}
\expandafter\def\csname GW250205_215215_GSTLALMASSRATIO\endcsname{\reviewed{0.96}}
\expandafter\def\csname GW250206_212530_GSTLALMASSRATIO\endcsname{\reviewed{0.54}}
\expandafter\def\csname GW250207_115645_GSTLALMASSRATIO\endcsname{\reviewed{1.04}}
\expandafter\def\csname GW250207_160944_GSTLALMASSRATIO\endcsname{\reviewed{1.04}}
\expandafter\def\csname GW250208_035106_GSTLALMASSRATIO\endcsname{\reviewed{0.75}}
\expandafter\def\csname GW250208_112702_GSTLALMASSRATIO\endcsname{\reviewed{0.88}}
\expandafter\def\csname GW250209_211438_GSTLALMASSRATIO\endcsname{\reviewed{0.96}}
\expandafter\def\csname GW250210_123213_GSTLALMASSRATIO\endcsname{\reviewed{0.95}}
\expandafter\def\csname GW250211_022546_GSTLALMASSRATIO\endcsname{\reviewed{1.09}}
\expandafter\def\csname GW250211_043543_GSTLALMASSRATIO\endcsname{\reviewed{1.04}}
\expandafter\def\csname GW250213_151127_GSTLALMASSRATIO\endcsname{\reviewed{0.73}}
\expandafter\def\csname GW250226_224838_GSTLALMASSRATIO\endcsname{\reviewed{0.88}}
\expandafter\def\csname GW250227_001245_GSTLALMASSRATIO\endcsname{\reviewed{0.88}}
\expandafter\def\csname GW250228_013839_GSTLALMASSRATIO\endcsname{\reviewed{0.88}}
\expandafter\def\csname GW250304_014131_GSTLALMASSRATIO\endcsname{\reviewed{0.37}}
\expandafter\def\csname GW250304_062245_GSTLALMASSRATIO\endcsname{\reviewed{0.26}}
\expandafter\def\csname GW250313_022623_GSTLALMASSRATIO\endcsname{\reviewed{0.92}}
\expandafter\def\csname GW250315_015805_GSTLALMASSRATIO\endcsname{\reviewed{1.13}}
\expandafter\def\csname GW250319_062536_GSTLALMASSRATIO\endcsname{\reviewed{0.58}}
\expandafter\def\csname GW250319_125814_GSTLALMASSRATIO\endcsname{\reviewed{0.96}}
\expandafter\def\csname GW250321_024326_GSTLALMASSRATIO\endcsname{\reviewed{0.81}}
\expandafter\def\csname GW250326_015406_GSTLALMASSRATIO\endcsname{\reviewed{0.96}}
\expandafter\def\csname GW250327_015331_GSTLALMASSRATIO\endcsname{\reviewed{0.43}}
\expandafter\def\csname GW250328_054027_GSTLALMASSRATIO\endcsname{\reviewed{0.52}}
\expandafter\def\csname GW250331_013448_GSTLALMASSRATIO\endcsname{\reviewed{0.66}}
\expandafter\def\csname GW250619_203353_GSTLALMASSRATIO\endcsname{\reviewed{0.81}}
\expandafter\def\csname GW250628_182319_GSTLALMASSRATIO\endcsname{\reviewed{0.51}}
\expandafter\def\csname GW250629_055036_GSTLALMASSRATIO\endcsname{\reviewed{0.96}}
\expandafter\def\csname GW250629_121304_GSTLALMASSRATIO\endcsname{\reviewed{0.17}}
\expandafter\def\csname GW250701_203440_GSTLALMASSRATIO\endcsname{\reviewed{0.69}}
\expandafter\def\csname GW250701_231746_GSTLALMASSRATIO\endcsname{\reviewed{0.30}}
\expandafter\def\csname GW250702_133200_GSTLALMASSRATIO\endcsname{\reviewed{1.13}}
\expandafter\def\csname GW250704_043048_GSTLALMASSRATIO\endcsname{\reviewed{0.98}}
\expandafter\def\csname GW250704_132820_GSTLALMASSRATIO\endcsname{\reviewed{0.96}}
\expandafter\def\csname GW250705_162956_GSTLALMASSRATIO\endcsname{\reviewed{0.56}}
\expandafter\def\csname GW250711_032725_GSTLALMASSRATIO\endcsname{\reviewed{1.13}}
\expandafter\def\csname GW250711_064646_GSTLALMASSRATIO\endcsname{\reviewed{\text{--}}}
\expandafter\def\csname GW250712_142532_GSTLALMASSRATIO\endcsname{\reviewed{0.45}}
\expandafter\def\csname GW250717_090104_GSTLALMASSRATIO\endcsname{\reviewed{1.13}}
\expandafter\def\csname GW250725_040944_GSTLALMASSRATIO\endcsname{\reviewed{0.29}}
\expandafter\def\csname GW250725_042050_GSTLALMASSRATIO\endcsname{\reviewed{0.25}}
\expandafter\def\csname GW250726_082815_GSTLALMASSRATIO\endcsname{\reviewed{0.53}}
\expandafter\def\csname GW250727_180329_GSTLALMASSRATIO\endcsname{\reviewed{0.45}}
\expandafter\def\csname GW250727_200148_GSTLALMASSRATIO\endcsname{\reviewed{0.63}}
\expandafter\def\csname GW250727_220426_GSTLALMASSRATIO\endcsname{\reviewed{0.58}}
\expandafter\def\csname GW250802_202512_GSTLALMASSRATIO\endcsname{\reviewed{0.25}}
\expandafter\def\csname GW250802_223937_GSTLALMASSRATIO\endcsname{\reviewed{1.04}}
\expandafter\def\csname GW250804_005531_GSTLALMASSRATIO\endcsname{\reviewed{\text{--}}}
\expandafter\def\csname GW250805_134908_GSTLALMASSRATIO\endcsname{\reviewed{\text{--}}}
\expandafter\def\csname GW250806_074831_GSTLALMASSRATIO\endcsname{\reviewed{0.27}}
\expandafter\def\csname GW250810_024336_GSTLALMASSRATIO\endcsname{\reviewed{0.75}}
\expandafter\def\csname GW250810_091103_GSTLALMASSRATIO\endcsname{\reviewed{\text{--}}}
\expandafter\def\csname GW250810_142357_GSTLALMASSRATIO\endcsname{\reviewed{0.67}}
\expandafter\def\csname GW250813_021200_GSTLALMASSRATIO\endcsname{\reviewed{0.75}}
\expandafter\def\csname GW250815_155141_GSTLALMASSRATIO\endcsname{\reviewed{1.00}}
\expandafter\def\csname GW250816_090243_GSTLALMASSRATIO\endcsname{\reviewed{\text{--}}}
\expandafter\def\csname GW250818_020858_GSTLALMASSRATIO\endcsname{\reviewed{0.72}}
\expandafter\def\csname GW250827_012757_GSTLALMASSRATIO\endcsname{\reviewed{0.69}}
\expandafter\def\csname GW250827_224940_GSTLALMASSRATIO\endcsname{\reviewed{0.72}}
\expandafter\def\csname GW250830_032709_GSTLALMASSRATIO\endcsname{\reviewed{0.58}}
\expandafter\def\csname GW250830_102418_GSTLALMASSRATIO\endcsname{\reviewed{0.64}}
\expandafter\def\csname GW250901_185941_GSTLALMASSRATIO\endcsname{\reviewed{0.72}}
\expandafter\def\csname GW250903_191818_GSTLALMASSRATIO\endcsname{\reviewed{0.85}}
\expandafter\def\csname GW250904_033307_GSTLALMASSRATIO\endcsname{\reviewed{0.96}}
\expandafter\def\csname GW250904_102208_GSTLALMASSRATIO\endcsname{\reviewed{1.13}}
\expandafter\def\csname GW250904_134952_GSTLALMASSRATIO\endcsname{\reviewed{1.04}}
\expandafter\def\csname GW250906_122359_GSTLALMASSRATIO\endcsname{\reviewed{1.06}}
\expandafter\def\csname GW250908_143428_GSTLALMASSRATIO\endcsname{\reviewed{0.72}}
\expandafter\def\csname GW250911_074639_GSTLALMASSRATIO\endcsname{\reviewed{0.52}}
\expandafter\def\csname GW250912_064008_GSTLALMASSRATIO\endcsname{\reviewed{0.96}}
\expandafter\def\csname GW250912_200417_GSTLALMASSRATIO\endcsname{\reviewed{0.45}}
\expandafter\def\csname GW250917_132154_GSTLALMASSRATIO\endcsname{\reviewed{0.42}}
\expandafter\def\csname GW250926_021111_GSTLALMASSRATIO\endcsname{\reviewed{0.88}}
\expandafter\def\csname GW250927_152448_GSTLALMASSRATIO\endcsname{\reviewed{0.75}}
\expandafter\def\csname GW250927_173041_GSTLALMASSRATIO\endcsname{\reviewed{0.75}}
\expandafter\def\csname GW250929_002732_GSTLALMASSRATIO\endcsname{\reviewed{0.63}}
\expandafter\def\csname GW250929_024108_GSTLALMASSRATIO\endcsname{\reviewed{0.69}}
\expandafter\def\csname GW251006_233717_GSTLALMASSRATIO\endcsname{\reviewed{\text{--}}}
\expandafter\def\csname GW251007_073016_GSTLALMASSRATIO\endcsname{\reviewed{\text{--}}}
\expandafter\def\csname GW251013_024414_GSTLALMASSRATIO\endcsname{\reviewed{1.04}}
\expandafter\def\csname GW251014_113323_GSTLALMASSRATIO\endcsname{\reviewed{0.47}}
\expandafter\def\csname GW251016_125505_GSTLALMASSRATIO\endcsname{\reviewed{0.69}}
\expandafter\def\csname GW251018_152547_GSTLALMASSRATIO\endcsname{\reviewed{0.81}}
\expandafter\def\csname GW251021_032215_GSTLALMASSRATIO\endcsname{\reviewed{0.58}}
\expandafter\def\csname GW251026_211605_GSTLALMASSRATIO\endcsname{\reviewed{0.72}}
\expandafter\def\csname GW251031_185915_GSTLALMASSRATIO\endcsname{\reviewed{0.58}}
\expandafter\def\csname GW251103_220526_GSTLALMASSRATIO\endcsname{\reviewed{0.32}}
\expandafter\def\csname GW251105_125919_GSTLALMASSRATIO\endcsname{\reviewed{0.53}}
\expandafter\def\csname GW251108_103243_GSTLALMASSRATIO\endcsname{\reviewed{0.43}}
\expandafter\def\csname GW251108_173726_GSTLALMASSRATIO\endcsname{\reviewed{1.09}}
\expandafter\def\csname GW251108_191328_GSTLALMASSRATIO\endcsname{\reviewed{0.49}}
\expandafter\def\csname GW251110_054357_GSTLALMASSRATIO\endcsname{\reviewed{1.04}}
\expandafter\def\csname GW251116_232221_GSTLALMASSRATIO\endcsname{\reviewed{0.88}}
\expandafter\def\csname GW251117_213833_GSTLALMASSRATIO\endcsname{\reviewed{0.53}}

\expandafter\def\csname GW250129_035022_GSTLALCHIRPMASS\endcsname{\reviewed{122.00}}
\expandafter\def\csname GW250129_170803_GSTLALCHIRPMASS\endcsname{\reviewed{155.56}}
\expandafter\def\csname GW250131_031041_GSTLALCHIRPMASS\endcsname{\reviewed{26.00}}
\expandafter\def\csname GW250202_184902_GSTLALCHIRPMASS\endcsname{\reviewed{52.89}}
\expandafter\def\csname GW250204_052240_GSTLALCHIRPMASS\endcsname{\reviewed{56.25}}
\expandafter\def\csname GW250204_055259_GSTLALCHIRPMASS\endcsname{\reviewed{24.93}}
\expandafter\def\csname GW250205_103541_GSTLALCHIRPMASS\endcsname{\reviewed{10.15}}
\expandafter\def\csname GW250205_215215_GSTLALCHIRPMASS\endcsname{\reviewed{30.73}}
\expandafter\def\csname GW250206_212530_GSTLALCHIRPMASS\endcsname{\reviewed{1.99}}
\expandafter\def\csname GW250207_115645_GSTLALCHIRPMASS\endcsname{\reviewed{29.47}}
\expandafter\def\csname GW250207_160944_GSTLALCHIRPMASS\endcsname{\reviewed{57.52}}
\expandafter\def\csname GW250208_035106_GSTLALCHIRPMASS\endcsname{\reviewed{57.40}}
\expandafter\def\csname GW250208_112702_GSTLALCHIRPMASS\endcsname{\reviewed{122.00}}
\expandafter\def\csname GW250209_211438_GSTLALCHIRPMASS\endcsname{\reviewed{36.32}}
\expandafter\def\csname GW250210_123213_GSTLALCHIRPMASS\endcsname{\reviewed{195.31}}
\expandafter\def\csname GW250211_022546_GSTLALCHIRPMASS\endcsname{\reviewed{11.04}}
\expandafter\def\csname GW250211_043543_GSTLALCHIRPMASS\endcsname{\reviewed{34.83}}
\expandafter\def\csname GW250213_151127_GSTLALCHIRPMASS\endcsname{\reviewed{9.82}}
\expandafter\def\csname GW250226_224838_GSTLALCHIRPMASS\endcsname{\reviewed{44.75}}
\expandafter\def\csname GW250227_001245_GSTLALCHIRPMASS\endcsname{\reviewed{37.86}}
\expandafter\def\csname GW250228_013839_GSTLALCHIRPMASS\endcsname{\reviewed{37.86}}
\expandafter\def\csname GW250304_014131_GSTLALCHIRPMASS\endcsname{\reviewed{18.55}}
\expandafter\def\csname GW250304_062245_GSTLALCHIRPMASS\endcsname{\reviewed{15.42}}
\expandafter\def\csname GW250313_022623_GSTLALCHIRPMASS\endcsname{\reviewed{23.42}}
\expandafter\def\csname GW250315_015805_GSTLALCHIRPMASS\endcsname{\reviewed{87.33}}
\expandafter\def\csname GW250319_062536_GSTLALCHIRPMASS\endcsname{\reviewed{64.73}}
\expandafter\def\csname GW250319_125814_GSTLALCHIRPMASS\endcsname{\reviewed{36.32}}
\expandafter\def\csname GW250321_024326_GSTLALCHIRPMASS\endcsname{\reviewed{144.10}}
\expandafter\def\csname GW250326_015406_GSTLALCHIRPMASS\endcsname{\reviewed{50.74}}
\expandafter\def\csname GW250327_015331_GSTLALCHIRPMASS\endcsname{\reviewed{12.30}}
\expandafter\def\csname GW250328_054027_GSTLALCHIRPMASS\endcsname{\reviewed{8.96}}
\expandafter\def\csname GW250331_013448_GSTLALCHIRPMASS\endcsname{\reviewed{21.45}}
\expandafter\def\csname GW250619_203353_GSTLALCHIRPMASS\endcsname{\reviewed{144.10}}
\expandafter\def\csname GW250628_182319_GSTLALCHIRPMASS\endcsname{\reviewed{10.47}}
\expandafter\def\csname GW250629_055036_GSTLALCHIRPMASS\endcsname{\reviewed{112.26}}
\expandafter\def\csname GW250629_121304_GSTLALCHIRPMASS\endcsname{\reviewed{44.89}}
\expandafter\def\csname GW250701_203440_GSTLALCHIRPMASS\endcsname{\reviewed{29.37}}
\expandafter\def\csname GW250701_231746_GSTLALCHIRPMASS\endcsname{\reviewed{23.10}}
\expandafter\def\csname GW250702_133200_GSTLALCHIRPMASS\endcsname{\reviewed{37.86}}
\expandafter\def\csname GW250704_043048_GSTLALCHIRPMASS\endcsname{\reviewed{9.05}}
\expandafter\def\csname GW250704_132820_GSTLALCHIRPMASS\endcsname{\reviewed{112.26}}
\expandafter\def\csname GW250705_162956_GSTLALCHIRPMASS\endcsname{\reviewed{12.94}}
\expandafter\def\csname GW250711_032725_GSTLALCHIRPMASS\endcsname{\reviewed{103.22}}
\expandafter\def\csname GW250711_064646_GSTLALCHIRPMASS\endcsname{\reviewed{\text{--}}}
\expandafter\def\csname GW250712_142532_GSTLALCHIRPMASS\endcsname{\reviewed{37.29}}
\expandafter\def\csname GW250717_090104_GSTLALCHIRPMASS\endcsname{\reviewed{55.14}}
\expandafter\def\csname GW250725_040944_GSTLALCHIRPMASS\endcsname{\reviewed{14.86}}
\expandafter\def\csname GW250725_042050_GSTLALCHIRPMASS\endcsname{\reviewed{24.88}}
\expandafter\def\csname GW250726_082815_GSTLALCHIRPMASS\endcsname{\reviewed{56.97}}
\expandafter\def\csname GW250727_180329_GSTLALCHIRPMASS\endcsname{\reviewed{31.55}}
\expandafter\def\csname GW250727_200148_GSTLALCHIRPMASS\endcsname{\reviewed{37.67}}
\expandafter\def\csname GW250727_220426_GSTLALCHIRPMASS\endcsname{\reviewed{54.77}}
\expandafter\def\csname GW250802_202512_GSTLALCHIRPMASS\endcsname{\reviewed{34.75}}
\expandafter\def\csname GW250802_223937_GSTLALCHIRPMASS\endcsname{\reviewed{80.36}}
\expandafter\def\csname GW250804_005531_GSTLALCHIRPMASS\endcsname{\reviewed{\text{--}}}
\expandafter\def\csname GW250805_134908_GSTLALCHIRPMASS\endcsname{\reviewed{\text{--}}}
\expandafter\def\csname GW250806_074831_GSTLALCHIRPMASS\endcsname{\reviewed{33.49}}
\expandafter\def\csname GW250810_024336_GSTLALCHIRPMASS\endcsname{\reviewed{41.09}}
\expandafter\def\csname GW250810_091103_GSTLALCHIRPMASS\endcsname{\reviewed{\text{--}}}
\expandafter\def\csname GW250810_142357_GSTLALCHIRPMASS\endcsname{\reviewed{8.65}}
\expandafter\def\csname GW250813_021200_GSTLALCHIRPMASS\endcsname{\reviewed{30.66}}
\expandafter\def\csname GW250815_155141_GSTLALCHIRPMASS\endcsname{\reviewed{101.13}}
\expandafter\def\csname GW250816_090243_GSTLALCHIRPMASS\endcsname{\reviewed{\text{--}}}
\expandafter\def\csname GW250818_020858_GSTLALCHIRPMASS\endcsname{\reviewed{13.56}}
\expandafter\def\csname GW250827_012757_GSTLALCHIRPMASS\endcsname{\reviewed{36.19}}
\expandafter\def\csname GW250827_224940_GSTLALCHIRPMASS\endcsname{\reviewed{12.48}}
\expandafter\def\csname GW250830_032709_GSTLALCHIRPMASS\endcsname{\reviewed{76.51}}
\expandafter\def\csname GW250830_102418_GSTLALCHIRPMASS\endcsname{\reviewed{8.64}}
\expandafter\def\csname GW250901_185941_GSTLALCHIRPMASS\endcsname{\reviewed{22.40}}
\expandafter\def\csname GW250903_191818_GSTLALCHIRPMASS\endcsname{\reviewed{22.45}}
\expandafter\def\csname GW250904_033307_GSTLALCHIRPMASS\endcsname{\reviewed{34.83}}
\expandafter\def\csname GW250904_102208_GSTLALCHIRPMASS\endcsname{\reviewed{44.75}}
\expandafter\def\csname GW250904_134952_GSTLALCHIRPMASS\endcsname{\reviewed{24.93}}
\expandafter\def\csname GW250906_122359_GSTLALCHIRPMASS\endcsname{\reviewed{9.44}}
\expandafter\def\csname GW250908_143428_GSTLALCHIRPMASS\endcsname{\reviewed{13.56}}
\expandafter\def\csname GW250911_074639_GSTLALCHIRPMASS\endcsname{\reviewed{9.74}}
\expandafter\def\csname GW250912_064008_GSTLALCHIRPMASS\endcsname{\reviewed{83.78}}
\expandafter\def\csname GW250912_200417_GSTLALCHIRPMASS\endcsname{\reviewed{37.29}}
\expandafter\def\csname GW250917_132154_GSTLALCHIRPMASS\endcsname{\reviewed{9.47}}
\expandafter\def\csname GW250926_021111_GSTLALCHIRPMASS\endcsname{\reviewed{55.14}}
\expandafter\def\csname GW250927_152448_GSTLALCHIRPMASS\endcsname{\reviewed{80.19}}
\expandafter\def\csname GW250927_173041_GSTLALCHIRPMASS\endcsname{\reviewed{41.09}}
\expandafter\def\csname GW250929_002732_GSTLALCHIRPMASS\endcsname{\reviewed{37.67}}
\expandafter\def\csname GW250929_024108_GSTLALCHIRPMASS\endcsname{\reviewed{50.56}}
\expandafter\def\csname GW251006_233717_GSTLALCHIRPMASS\endcsname{\reviewed{\text{--}}}
\expandafter\def\csname GW251007_073016_GSTLALCHIRPMASS\endcsname{\reviewed{\text{--}}}
\expandafter\def\csname GW251013_024414_GSTLALCHIRPMASS\endcsname{\reviewed{80.36}}
\expandafter\def\csname GW251014_113323_GSTLALCHIRPMASS\endcsname{\reviewed{12.87}}
\expandafter\def\csname GW251016_125505_GSTLALCHIRPMASS\endcsname{\reviewed{137.87}}
\expandafter\def\csname GW251018_152547_GSTLALCHIRPMASS\endcsname{\reviewed{90.99}}
\expandafter\def\csname GW251021_032215_GSTLALCHIRPMASS\endcsname{\reviewed{90.43}}
\expandafter\def\csname GW251026_211605_GSTLALCHIRPMASS\endcsname{\reviewed{10.56}}
\expandafter\def\csname GW251031_185915_GSTLALCHIRPMASS\endcsname{\reviewed{64.73}}
\expandafter\def\csname GW251103_220526_GSTLALCHIRPMASS\endcsname{\reviewed{22.25}}
\expandafter\def\csname GW251105_125919_GSTLALCHIRPMASS\endcsname{\reviewed{40.78}}
\expandafter\def\csname GW251108_103243_GSTLALCHIRPMASS\endcsname{\reviewed{10.41}}
\expandafter\def\csname GW251108_173726_GSTLALCHIRPMASS\endcsname{\reviewed{54.02}}
\expandafter\def\csname GW251108_191328_GSTLALCHIRPMASS\endcsname{\reviewed{35.88}}
\expandafter\def\csname GW251110_054357_GSTLALCHIRPMASS\endcsname{\reviewed{29.47}}
\expandafter\def\csname GW251116_232221_GSTLALCHIRPMASS\endcsname{\reviewed{37.86}}
\expandafter\def\csname GW251117_213833_GSTLALCHIRPMASS\endcsname{\reviewed{40.78}}

\expandafter\def\csname GW250129_035022_MBTAMASSONE\endcsname{\reviewed{\text{--}}}
\expandafter\def\csname GW250129_170803_MBTAMASSONE\endcsname{\reviewed{\text{--}}}
\expandafter\def\csname GW250131_031041_MBTAMASSONE\endcsname{\reviewed{\text{--}}}
\expandafter\def\csname GW250202_184902_MBTAMASSONE\endcsname{\reviewed{77.46}}
\expandafter\def\csname GW250204_052240_MBTAMASSONE\endcsname{\reviewed{105.41}}
\expandafter\def\csname GW250204_055259_MBTAMASSONE\endcsname{\reviewed{32.84}}
\expandafter\def\csname GW250205_103541_MBTAMASSONE\endcsname{\reviewed{17.42}}
\expandafter\def\csname GW250205_215215_MBTAMASSONE\endcsname{\reviewed{38.45}}
\expandafter\def\csname GW250206_212530_MBTAMASSONE\endcsname{\reviewed{5.26}}
\expandafter\def\csname GW250207_115645_MBTAMASSONE\endcsname{\reviewed{61.40}}
\expandafter\def\csname GW250207_160944_MBTAMASSONE\endcsname{\reviewed{76.59}}
\expandafter\def\csname GW250208_035106_MBTAMASSONE\endcsname{\reviewed{74.67}}
\expandafter\def\csname GW250208_112702_MBTAMASSONE\endcsname{\reviewed{230.75}}
\expandafter\def\csname GW250209_211438_MBTAMASSONE\endcsname{\reviewed{67.86}}
\expandafter\def\csname GW250210_123213_MBTAMASSONE\endcsname{\reviewed{\text{--}}}
\expandafter\def\csname GW250211_022546_MBTAMASSONE\endcsname{\reviewed{15.73}}
\expandafter\def\csname GW250211_043543_MBTAMASSONE\endcsname{\reviewed{38.45}}
\expandafter\def\csname GW250213_151127_MBTAMASSONE\endcsname{\reviewed{14.64}}
\expandafter\def\csname GW250226_224838_MBTAMASSONE\endcsname{\reviewed{60.78}}
\expandafter\def\csname GW250227_001245_MBTAMASSONE\endcsname{\reviewed{53.85}}
\expandafter\def\csname GW250228_013839_MBTAMASSONE\endcsname{\reviewed{\text{--}}}
\expandafter\def\csname GW250304_014131_MBTAMASSONE\endcsname{\reviewed{25.29}}
\expandafter\def\csname GW250304_062245_MBTAMASSONE\endcsname{\reviewed{23.87}}
\expandafter\def\csname GW250313_022623_MBTAMASSONE\endcsname{\reviewed{\text{--}}}
\expandafter\def\csname GW250315_015805_MBTAMASSONE\endcsname{\reviewed{\text{--}}}
\expandafter\def\csname GW250319_062536_MBTAMASSONE\endcsname{\reviewed{105.41}}
\expandafter\def\csname GW250319_125814_MBTAMASSONE\endcsname{\reviewed{43.44}}
\expandafter\def\csname GW250321_024326_MBTAMASSONE\endcsname{\reviewed{106.01}}
\expandafter\def\csname GW250326_015406_MBTAMASSONE\endcsname{\reviewed{57.86}}
\expandafter\def\csname GW250327_015331_MBTAMASSONE\endcsname{\reviewed{15.71}}
\expandafter\def\csname GW250328_054027_MBTAMASSONE\endcsname{\reviewed{13.21}}
\expandafter\def\csname GW250331_013448_MBTAMASSONE\endcsname{\reviewed{32.68}}
\expandafter\def\csname GW250619_203353_MBTAMASSONE\endcsname{\reviewed{\text{--}}}
\expandafter\def\csname GW250628_182319_MBTAMASSONE\endcsname{\reviewed{17.97}}
\expandafter\def\csname GW250629_055036_MBTAMASSONE\endcsname{\reviewed{152.92}}
\expandafter\def\csname GW250629_121304_MBTAMASSONE\endcsname{\reviewed{130.48}}
\expandafter\def\csname GW250701_203440_MBTAMASSONE\endcsname{\reviewed{47.40}}
\expandafter\def\csname GW250701_231746_MBTAMASSONE\endcsname{\reviewed{50.96}}
\expandafter\def\csname GW250702_133200_MBTAMASSONE\endcsname{\reviewed{48.89}}
\expandafter\def\csname GW250704_043048_MBTAMASSONE\endcsname{\reviewed{13.64}}
\expandafter\def\csname GW250704_132820_MBTAMASSONE\endcsname{\reviewed{148.96}}
\expandafter\def\csname GW250705_162956_MBTAMASSONE\endcsname{\reviewed{20.16}}
\expandafter\def\csname GW250711_032725_MBTAMASSONE\endcsname{\reviewed{130.48}}
\expandafter\def\csname GW250711_064646_MBTAMASSONE\endcsname{\reviewed{\text{--}}}
\expandafter\def\csname GW250712_142532_MBTAMASSONE\endcsname{\reviewed{58.10}}
\expandafter\def\csname GW250717_090104_MBTAMASSONE\endcsname{\reviewed{74.83}}
\expandafter\def\csname GW250725_040944_MBTAMASSONE\endcsname{\reviewed{26.12}}
\expandafter\def\csname GW250725_042050_MBTAMASSONE\endcsname{\reviewed{52.82}}
\expandafter\def\csname GW250726_082815_MBTAMASSONE\endcsname{\reviewed{76.59}}
\expandafter\def\csname GW250727_180329_MBTAMASSONE\endcsname{\reviewed{55.57}}
\expandafter\def\csname GW250727_200148_MBTAMASSONE\endcsname{\reviewed{56.46}}
\expandafter\def\csname GW250727_220426_MBTAMASSONE\endcsname{\reviewed{81.18}}
\expandafter\def\csname GW250802_202512_MBTAMASSONE\endcsname{\reviewed{100.15}}
\expandafter\def\csname GW250802_223937_MBTAMASSONE\endcsname{\reviewed{114.27}}
\expandafter\def\csname GW250804_005531_MBTAMASSONE\endcsname{\reviewed{\text{--}}}
\expandafter\def\csname GW250805_134908_MBTAMASSONE\endcsname{\reviewed{190.13}}
\expandafter\def\csname GW250806_074831_MBTAMASSONE\endcsname{\reviewed{\text{--}}}
\expandafter\def\csname GW250810_024336_MBTAMASSONE\endcsname{\reviewed{82.46}}
\expandafter\def\csname GW250810_091103_MBTAMASSONE\endcsname{\reviewed{\text{--}}}
\expandafter\def\csname GW250810_142357_MBTAMASSONE\endcsname{\reviewed{13.13}}
\expandafter\def\csname GW250813_021200_MBTAMASSONE\endcsname{\reviewed{43.34}}
\expandafter\def\csname GW250815_155141_MBTAMASSONE\endcsname{\reviewed{\text{--}}}
\expandafter\def\csname GW250816_090243_MBTAMASSONE\endcsname{\reviewed{\text{--}}}
\expandafter\def\csname GW250818_020858_MBTAMASSONE\endcsname{\reviewed{23.78}}
\expandafter\def\csname GW250827_012757_MBTAMASSONE\endcsname{\reviewed{56.46}}
\expandafter\def\csname GW250827_224940_MBTAMASSONE\endcsname{\reviewed{15.53}}
\expandafter\def\csname GW250830_032709_MBTAMASSONE\endcsname{\reviewed{105.41}}
\expandafter\def\csname GW250830_102418_MBTAMASSONE\endcsname{\reviewed{12.52}}
\expandafter\def\csname GW250901_185941_MBTAMASSONE\endcsname{\reviewed{26.40}}
\expandafter\def\csname GW250903_191818_MBTAMASSONE\endcsname{\reviewed{27.55}}
\expandafter\def\csname GW250904_033307_MBTAMASSONE\endcsname{\reviewed{55.57}}
\expandafter\def\csname GW250904_102208_MBTAMASSONE\endcsname{\reviewed{59.12}}
\expandafter\def\csname GW250904_134952_MBTAMASSONE\endcsname{\reviewed{36.95}}
\expandafter\def\csname GW250906_122359_MBTAMASSONE\endcsname{\reviewed{13.73}}
\expandafter\def\csname GW250908_143428_MBTAMASSONE\endcsname{\reviewed{26.49}}
\expandafter\def\csname GW250911_074639_MBTAMASSONE\endcsname{\reviewed{13.47}}
\expandafter\def\csname GW250912_064008_MBTAMASSONE\endcsname{\reviewed{115.37}}
\expandafter\def\csname GW250912_200417_MBTAMASSONE\endcsname{\reviewed{\text{--}}}
\expandafter\def\csname GW250917_132154_MBTAMASSONE\endcsname{\reviewed{13.81}}
\expandafter\def\csname GW250926_021111_MBTAMASSONE\endcsname{\reviewed{80.37}}
\expandafter\def\csname GW250927_152448_MBTAMASSONE\endcsname{\reviewed{\text{--}}}
\expandafter\def\csname GW250927_173041_MBTAMASSONE\endcsname{\reviewed{89.61}}
\expandafter\def\csname GW250929_002732_MBTAMASSONE\endcsname{\reviewed{46.22}}
\expandafter\def\csname GW250929_024108_MBTAMASSONE\endcsname{\reviewed{81.37}}
\expandafter\def\csname GW251006_233717_MBTAMASSONE\endcsname{\reviewed{19.85}}
\expandafter\def\csname GW251007_073016_MBTAMASSONE\endcsname{\reviewed{45.11}}
\expandafter\def\csname GW251013_024414_MBTAMASSONE\endcsname{\reviewed{124.13}}
\expandafter\def\csname GW251014_113323_MBTAMASSONE\endcsname{\reviewed{24.49}}
\expandafter\def\csname GW251016_125505_MBTAMASSONE\endcsname{\reviewed{\text{--}}}
\expandafter\def\csname GW251018_152547_MBTAMASSONE\endcsname{\reviewed{115.81}}
\expandafter\def\csname GW251021_032215_MBTAMASSONE\endcsname{\reviewed{148.96}}
\expandafter\def\csname GW251026_211605_MBTAMASSONE\endcsname{\reviewed{18.03}}
\expandafter\def\csname GW251031_185915_MBTAMASSONE\endcsname{\reviewed{98.37}}
\expandafter\def\csname GW251103_220526_MBTAMASSONE\endcsname{\reviewed{36.84}}
\expandafter\def\csname GW251105_125919_MBTAMASSONE\endcsname{\reviewed{73.96}}
\expandafter\def\csname GW251108_103243_MBTAMASSONE\endcsname{\reviewed{20.30}}
\expandafter\def\csname GW251108_173726_MBTAMASSONE\endcsname{\reviewed{\text{--}}}
\expandafter\def\csname GW251108_191328_MBTAMASSONE\endcsname{\reviewed{62.52}}
\expandafter\def\csname GW251110_054357_MBTAMASSONE\endcsname{\reviewed{40.47}}
\expandafter\def\csname GW251116_232221_MBTAMASSONE\endcsname{\reviewed{43.44}}
\expandafter\def\csname GW251117_213833_MBTAMASSONE\endcsname{\reviewed{66.91}}

\expandafter\def\csname GW250129_035022_MBTAMASSTWO\endcsname{\reviewed{\text{--}}}
\expandafter\def\csname GW250129_170803_MBTAMASSTWO\endcsname{\reviewed{\text{--}}}
\expandafter\def\csname GW250131_031041_MBTAMASSTWO\endcsname{\reviewed{\text{--}}}
\expandafter\def\csname GW250202_184902_MBTAMASSTWO\endcsname{\reviewed{28.51}}
\expandafter\def\csname GW250204_052240_MBTAMASSTWO\endcsname{\reviewed{44.84}}
\expandafter\def\csname GW250204_055259_MBTAMASSTWO\endcsname{\reviewed{25.08}}
\expandafter\def\csname GW250205_103541_MBTAMASSTWO\endcsname{\reviewed{8.18}}
\expandafter\def\csname GW250205_215215_MBTAMASSTWO\endcsname{\reviewed{34.29}}
\expandafter\def\csname GW250206_212530_MBTAMASSTWO\endcsname{\reviewed{1.11}}
\expandafter\def\csname GW250207_115645_MBTAMASSTWO\endcsname{\reviewed{23.45}}
\expandafter\def\csname GW250207_160944_MBTAMASSTWO\endcsname{\reviewed{56.05}}
\expandafter\def\csname GW250208_035106_MBTAMASSTWO\endcsname{\reviewed{31.88}}
\expandafter\def\csname GW250208_112702_MBTAMASSTWO\endcsname{\reviewed{14.36}}
\expandafter\def\csname GW250209_211438_MBTAMASSTWO\endcsname{\reviewed{24.20}}
\expandafter\def\csname GW250210_123213_MBTAMASSTWO\endcsname{\reviewed{\text{--}}}
\expandafter\def\csname GW250211_022546_MBTAMASSTWO\endcsname{\reviewed{10.48}}
\expandafter\def\csname GW250211_043543_MBTAMASSTWO\endcsname{\reviewed{34.29}}
\expandafter\def\csname GW250213_151127_MBTAMASSTWO\endcsname{\reviewed{8.83}}
\expandafter\def\csname GW250226_224838_MBTAMASSTWO\endcsname{\reviewed{52.29}}
\expandafter\def\csname GW250227_001245_MBTAMASSTWO\endcsname{\reviewed{42.94}}
\expandafter\def\csname GW250228_013839_MBTAMASSTWO\endcsname{\reviewed{\text{--}}}
\expandafter\def\csname GW250304_014131_MBTAMASSTWO\endcsname{\reviewed{16.96}}
\expandafter\def\csname GW250304_062245_MBTAMASSTWO\endcsname{\reviewed{14.01}}
\expandafter\def\csname GW250313_022623_MBTAMASSTWO\endcsname{\reviewed{\text{--}}}
\expandafter\def\csname GW250315_015805_MBTAMASSTWO\endcsname{\reviewed{\text{--}}}
\expandafter\def\csname GW250319_062536_MBTAMASSTWO\endcsname{\reviewed{44.84}}
\expandafter\def\csname GW250319_125814_MBTAMASSTWO\endcsname{\reviewed{39.86}}
\expandafter\def\csname GW250321_024326_MBTAMASSTWO\endcsname{\reviewed{37.87}}
\expandafter\def\csname GW250326_015406_MBTAMASSTWO\endcsname{\reviewed{50.65}}
\expandafter\def\csname GW250327_015331_MBTAMASSTWO\endcsname{\reviewed{12.64}}
\expandafter\def\csname GW250328_054027_MBTAMASSTWO\endcsname{\reviewed{8.11}}
\expandafter\def\csname GW250331_013448_MBTAMASSTWO\endcsname{\reviewed{23.75}}
\expandafter\def\csname GW250619_203353_MBTAMASSTWO\endcsname{\reviewed{\text{--}}}
\expandafter\def\csname GW250628_182319_MBTAMASSTWO\endcsname{\reviewed{8.33}}
\expandafter\def\csname GW250629_055036_MBTAMASSTWO\endcsname{\reviewed{8.69}}
\expandafter\def\csname GW250629_121304_MBTAMASSTWO\endcsname{\reviewed{15.92}}
\expandafter\def\csname GW250701_203440_MBTAMASSTWO\endcsname{\reviewed{42.28}}
\expandafter\def\csname GW250701_231746_MBTAMASSTWO\endcsname{\reviewed{17.20}}
\expandafter\def\csname GW250702_133200_MBTAMASSTWO\endcsname{\reviewed{24.83}}
\expandafter\def\csname GW250704_043048_MBTAMASSTWO\endcsname{\reviewed{8.24}}
\expandafter\def\csname GW250704_132820_MBTAMASSTWO\endcsname{\reviewed{50.81}}
\expandafter\def\csname GW250705_162956_MBTAMASSTWO\endcsname{\reviewed{11.17}}
\expandafter\def\csname GW250711_032725_MBTAMASSTWO\endcsname{\reviewed{15.92}}
\expandafter\def\csname GW250711_064646_MBTAMASSTWO\endcsname{\reviewed{\text{--}}}
\expandafter\def\csname GW250712_142532_MBTAMASSTWO\endcsname{\reviewed{25.38}}
\expandafter\def\csname GW250717_090104_MBTAMASSTWO\endcsname{\reviewed{57.22}}
\expandafter\def\csname GW250725_040944_MBTAMASSTWO\endcsname{\reviewed{9.68}}
\expandafter\def\csname GW250725_042050_MBTAMASSTWO\endcsname{\reviewed{17.85}}
\expandafter\def\csname GW250726_082815_MBTAMASSTWO\endcsname{\reviewed{56.05}}
\expandafter\def\csname GW250727_180329_MBTAMASSTWO\endcsname{\reviewed{22.76}}
\expandafter\def\csname GW250727_200148_MBTAMASSTWO\endcsname{\reviewed{33.00}}
\expandafter\def\csname GW250727_220426_MBTAMASSTWO\endcsname{\reviewed{29.53}}
\expandafter\def\csname GW250802_202512_MBTAMASSTWO\endcsname{\reviewed{20.93}}
\expandafter\def\csname GW250802_223937_MBTAMASSTWO\endcsname{\reviewed{6.39}}
\expandafter\def\csname GW250804_005531_MBTAMASSTWO\endcsname{\reviewed{\text{--}}}
\expandafter\def\csname GW250805_134908_MBTAMASSTWO\endcsname{\reviewed{19.96}}
\expandafter\def\csname GW250806_074831_MBTAMASSTWO\endcsname{\reviewed{\text{--}}}
\expandafter\def\csname GW250810_024336_MBTAMASSTWO\endcsname{\reviewed{13.50}}
\expandafter\def\csname GW250810_091103_MBTAMASSTWO\endcsname{\reviewed{\text{--}}}
\expandafter\def\csname GW250810_142357_MBTAMASSTWO\endcsname{\reviewed{7.77}}
\expandafter\def\csname GW250813_021200_MBTAMASSTWO\endcsname{\reviewed{25.83}}
\expandafter\def\csname GW250815_155141_MBTAMASSTWO\endcsname{\reviewed{\text{--}}}
\expandafter\def\csname GW250816_090243_MBTAMASSTWO\endcsname{\reviewed{\text{--}}}
\expandafter\def\csname GW250818_020858_MBTAMASSTWO\endcsname{\reviewed{10.30}}
\expandafter\def\csname GW250827_012757_MBTAMASSTWO\endcsname{\reviewed{33.00}}
\expandafter\def\csname GW250827_224940_MBTAMASSTWO\endcsname{\reviewed{13.18}}
\expandafter\def\csname GW250830_032709_MBTAMASSTWO\endcsname{\reviewed{44.84}}
\expandafter\def\csname GW250830_102418_MBTAMASSTWO\endcsname{\reviewed{8.13}}
\expandafter\def\csname GW250901_185941_MBTAMASSTWO\endcsname{\reviewed{22.05}}
\expandafter\def\csname GW250903_191818_MBTAMASSTWO\endcsname{\reviewed{25.28}}
\expandafter\def\csname GW250904_033307_MBTAMASSTWO\endcsname{\reviewed{22.76}}
\expandafter\def\csname GW250904_102208_MBTAMASSTWO\endcsname{\reviewed{42.23}}
\expandafter\def\csname GW250904_134952_MBTAMASSTWO\endcsname{\reviewed{23.96}}
\expandafter\def\csname GW250906_122359_MBTAMASSTWO\endcsname{\reviewed{8.60}}
\expandafter\def\csname GW250908_143428_MBTAMASSTWO\endcsname{\reviewed{8.99}}
\expandafter\def\csname GW250911_074639_MBTAMASSTWO\endcsname{\reviewed{9.39}}
\expandafter\def\csname GW250912_064008_MBTAMASSTWO\endcsname{\reviewed{72.37}}
\expandafter\def\csname GW250912_200417_MBTAMASSTWO\endcsname{\reviewed{\text{--}}}
\expandafter\def\csname GW250917_132154_MBTAMASSTWO\endcsname{\reviewed{8.51}}
\expandafter\def\csname GW250926_021111_MBTAMASSTWO\endcsname{\reviewed{36.56}}
\expandafter\def\csname GW250927_152448_MBTAMASSTWO\endcsname{\reviewed{\text{--}}}
\expandafter\def\csname GW250927_173041_MBTAMASSTWO\endcsname{\reviewed{13.02}}
\expandafter\def\csname GW250929_002732_MBTAMASSTWO\endcsname{\reviewed{42.54}}
\expandafter\def\csname GW250929_024108_MBTAMASSTWO\endcsname{\reviewed{7.45}}
\expandafter\def\csname GW251006_233717_MBTAMASSTWO\endcsname{\reviewed{7.14}}
\expandafter\def\csname GW251007_073016_MBTAMASSTWO\endcsname{\reviewed{4.58}}
\expandafter\def\csname GW251013_024414_MBTAMASSTWO\endcsname{\reviewed{43.30}}
\expandafter\def\csname GW251014_113323_MBTAMASSTWO\endcsname{\reviewed{9.27}}
\expandafter\def\csname GW251016_125505_MBTAMASSTWO\endcsname{\reviewed{\text{--}}}
\expandafter\def\csname GW251018_152547_MBTAMASSTWO\endcsname{\reviewed{16.67}}
\expandafter\def\csname GW251021_032215_MBTAMASSTWO\endcsname{\reviewed{50.81}}
\expandafter\def\csname GW251026_211605_MBTAMASSTWO\endcsname{\reviewed{8.33}}
\expandafter\def\csname GW251031_185915_MBTAMASSTWO\endcsname{\reviewed{48.10}}
\expandafter\def\csname GW251103_220526_MBTAMASSTWO\endcsname{\reviewed{13.35}}
\expandafter\def\csname GW251105_125919_MBTAMASSTWO\endcsname{\reviewed{26.04}}
\expandafter\def\csname GW251108_103243_MBTAMASSTWO\endcsname{\reviewed{7.29}}
\expandafter\def\csname GW251108_173726_MBTAMASSTWO\endcsname{\reviewed{\text{--}}}
\expandafter\def\csname GW251108_191328_MBTAMASSTWO\endcsname{\reviewed{45.62}}
\expandafter\def\csname GW251110_054357_MBTAMASSTWO\endcsname{\reviewed{28.55}}
\expandafter\def\csname GW251116_232221_MBTAMASSTWO\endcsname{\reviewed{39.86}}
\expandafter\def\csname GW251117_213833_MBTAMASSTWO\endcsname{\reviewed{30.25}}

\expandafter\def\csname GW250129_035022_MBTAMASSRATIO\endcsname{\reviewed{\text{--}}}
\expandafter\def\csname GW250129_170803_MBTAMASSRATIO\endcsname{\reviewed{\text{--}}}
\expandafter\def\csname GW250131_031041_MBTAMASSRATIO\endcsname{\reviewed{\text{--}}}
\expandafter\def\csname GW250202_184902_MBTAMASSRATIO\endcsname{\reviewed{0.37}}
\expandafter\def\csname GW250204_052240_MBTAMASSRATIO\endcsname{\reviewed{0.43}}
\expandafter\def\csname GW250204_055259_MBTAMASSRATIO\endcsname{\reviewed{0.76}}
\expandafter\def\csname GW250205_103541_MBTAMASSRATIO\endcsname{\reviewed{0.47}}
\expandafter\def\csname GW250205_215215_MBTAMASSRATIO\endcsname{\reviewed{0.89}}
\expandafter\def\csname GW250206_212530_MBTAMASSRATIO\endcsname{\reviewed{0.21}}
\expandafter\def\csname GW250207_115645_MBTAMASSRATIO\endcsname{\reviewed{0.38}}
\expandafter\def\csname GW250207_160944_MBTAMASSRATIO\endcsname{\reviewed{0.73}}
\expandafter\def\csname GW250208_035106_MBTAMASSRATIO\endcsname{\reviewed{0.43}}
\expandafter\def\csname GW250208_112702_MBTAMASSRATIO\endcsname{\reviewed{0.06}}
\expandafter\def\csname GW250209_211438_MBTAMASSRATIO\endcsname{\reviewed{0.36}}
\expandafter\def\csname GW250210_123213_MBTAMASSRATIO\endcsname{\reviewed{\text{--}}}
\expandafter\def\csname GW250211_022546_MBTAMASSRATIO\endcsname{\reviewed{0.67}}
\expandafter\def\csname GW250211_043543_MBTAMASSRATIO\endcsname{\reviewed{0.89}}
\expandafter\def\csname GW250213_151127_MBTAMASSRATIO\endcsname{\reviewed{0.60}}
\expandafter\def\csname GW250226_224838_MBTAMASSRATIO\endcsname{\reviewed{0.86}}
\expandafter\def\csname GW250227_001245_MBTAMASSRATIO\endcsname{\reviewed{0.80}}
\expandafter\def\csname GW250228_013839_MBTAMASSRATIO\endcsname{\reviewed{\text{--}}}
\expandafter\def\csname GW250304_014131_MBTAMASSRATIO\endcsname{\reviewed{0.67}}
\expandafter\def\csname GW250304_062245_MBTAMASSRATIO\endcsname{\reviewed{0.59}}
\expandafter\def\csname GW250313_022623_MBTAMASSRATIO\endcsname{\reviewed{\text{--}}}
\expandafter\def\csname GW250315_015805_MBTAMASSRATIO\endcsname{\reviewed{\text{--}}}
\expandafter\def\csname GW250319_062536_MBTAMASSRATIO\endcsname{\reviewed{0.43}}
\expandafter\def\csname GW250319_125814_MBTAMASSRATIO\endcsname{\reviewed{0.92}}
\expandafter\def\csname GW250321_024326_MBTAMASSRATIO\endcsname{\reviewed{0.36}}
\expandafter\def\csname GW250326_015406_MBTAMASSRATIO\endcsname{\reviewed{0.88}}
\expandafter\def\csname GW250327_015331_MBTAMASSRATIO\endcsname{\reviewed{0.80}}
\expandafter\def\csname GW250328_054027_MBTAMASSRATIO\endcsname{\reviewed{0.61}}
\expandafter\def\csname GW250331_013448_MBTAMASSRATIO\endcsname{\reviewed{0.73}}
\expandafter\def\csname GW250619_203353_MBTAMASSRATIO\endcsname{\reviewed{\text{--}}}
\expandafter\def\csname GW250628_182319_MBTAMASSRATIO\endcsname{\reviewed{0.46}}
\expandafter\def\csname GW250629_055036_MBTAMASSRATIO\endcsname{\reviewed{0.06}}
\expandafter\def\csname GW250629_121304_MBTAMASSRATIO\endcsname{\reviewed{0.12}}
\expandafter\def\csname GW250701_203440_MBTAMASSRATIO\endcsname{\reviewed{0.89}}
\expandafter\def\csname GW250701_231746_MBTAMASSRATIO\endcsname{\reviewed{0.34}}
\expandafter\def\csname GW250702_133200_MBTAMASSRATIO\endcsname{\reviewed{0.51}}
\expandafter\def\csname GW250704_043048_MBTAMASSRATIO\endcsname{\reviewed{0.60}}
\expandafter\def\csname GW250704_132820_MBTAMASSRATIO\endcsname{\reviewed{0.34}}
\expandafter\def\csname GW250705_162956_MBTAMASSRATIO\endcsname{\reviewed{0.55}}
\expandafter\def\csname GW250711_032725_MBTAMASSRATIO\endcsname{\reviewed{0.12}}
\expandafter\def\csname GW250711_064646_MBTAMASSRATIO\endcsname{\reviewed{\text{--}}}
\expandafter\def\csname GW250712_142532_MBTAMASSRATIO\endcsname{\reviewed{0.44}}
\expandafter\def\csname GW250717_090104_MBTAMASSRATIO\endcsname{\reviewed{0.76}}
\expandafter\def\csname GW250725_040944_MBTAMASSRATIO\endcsname{\reviewed{0.37}}
\expandafter\def\csname GW250725_042050_MBTAMASSRATIO\endcsname{\reviewed{0.34}}
\expandafter\def\csname GW250726_082815_MBTAMASSRATIO\endcsname{\reviewed{0.73}}
\expandafter\def\csname GW250727_180329_MBTAMASSRATIO\endcsname{\reviewed{0.41}}
\expandafter\def\csname GW250727_200148_MBTAMASSRATIO\endcsname{\reviewed{0.58}}
\expandafter\def\csname GW250727_220426_MBTAMASSRATIO\endcsname{\reviewed{0.36}}
\expandafter\def\csname GW250802_202512_MBTAMASSRATIO\endcsname{\reviewed{0.21}}
\expandafter\def\csname GW250802_223937_MBTAMASSRATIO\endcsname{\reviewed{0.06}}
\expandafter\def\csname GW250804_005531_MBTAMASSRATIO\endcsname{\reviewed{\text{--}}}
\expandafter\def\csname GW250805_134908_MBTAMASSRATIO\endcsname{\reviewed{0.10}}
\expandafter\def\csname GW250806_074831_MBTAMASSRATIO\endcsname{\reviewed{\text{--}}}
\expandafter\def\csname GW250810_024336_MBTAMASSRATIO\endcsname{\reviewed{0.16}}
\expandafter\def\csname GW250810_091103_MBTAMASSRATIO\endcsname{\reviewed{\text{--}}}
\expandafter\def\csname GW250810_142357_MBTAMASSRATIO\endcsname{\reviewed{0.59}}
\expandafter\def\csname GW250813_021200_MBTAMASSRATIO\endcsname{\reviewed{0.60}}
\expandafter\def\csname GW250815_155141_MBTAMASSRATIO\endcsname{\reviewed{\text{--}}}
\expandafter\def\csname GW250816_090243_MBTAMASSRATIO\endcsname{\reviewed{\text{--}}}
\expandafter\def\csname GW250818_020858_MBTAMASSRATIO\endcsname{\reviewed{0.43}}
\expandafter\def\csname GW250827_012757_MBTAMASSRATIO\endcsname{\reviewed{0.58}}
\expandafter\def\csname GW250827_224940_MBTAMASSRATIO\endcsname{\reviewed{0.85}}
\expandafter\def\csname GW250830_032709_MBTAMASSRATIO\endcsname{\reviewed{0.43}}
\expandafter\def\csname GW250830_102418_MBTAMASSRATIO\endcsname{\reviewed{0.65}}
\expandafter\def\csname GW250901_185941_MBTAMASSRATIO\endcsname{\reviewed{0.84}}
\expandafter\def\csname GW250903_191818_MBTAMASSRATIO\endcsname{\reviewed{0.92}}
\expandafter\def\csname GW250904_033307_MBTAMASSRATIO\endcsname{\reviewed{0.41}}
\expandafter\def\csname GW250904_102208_MBTAMASSRATIO\endcsname{\reviewed{0.71}}
\expandafter\def\csname GW250904_134952_MBTAMASSRATIO\endcsname{\reviewed{0.65}}
\expandafter\def\csname GW250906_122359_MBTAMASSRATIO\endcsname{\reviewed{0.63}}
\expandafter\def\csname GW250908_143428_MBTAMASSRATIO\endcsname{\reviewed{0.34}}
\expandafter\def\csname GW250911_074639_MBTAMASSRATIO\endcsname{\reviewed{0.70}}
\expandafter\def\csname GW250912_064008_MBTAMASSRATIO\endcsname{\reviewed{0.63}}
\expandafter\def\csname GW250912_200417_MBTAMASSRATIO\endcsname{\reviewed{\text{--}}}
\expandafter\def\csname GW250917_132154_MBTAMASSRATIO\endcsname{\reviewed{0.62}}
\expandafter\def\csname GW250926_021111_MBTAMASSRATIO\endcsname{\reviewed{0.45}}
\expandafter\def\csname GW250927_152448_MBTAMASSRATIO\endcsname{\reviewed{\text{--}}}
\expandafter\def\csname GW250927_173041_MBTAMASSRATIO\endcsname{\reviewed{0.15}}
\expandafter\def\csname GW250929_002732_MBTAMASSRATIO\endcsname{\reviewed{0.92}}
\expandafter\def\csname GW250929_024108_MBTAMASSRATIO\endcsname{\reviewed{0.09}}
\expandafter\def\csname GW251006_233717_MBTAMASSRATIO\endcsname{\reviewed{0.36}}
\expandafter\def\csname GW251007_073016_MBTAMASSRATIO\endcsname{\reviewed{0.10}}
\expandafter\def\csname GW251013_024414_MBTAMASSRATIO\endcsname{\reviewed{0.35}}
\expandafter\def\csname GW251014_113323_MBTAMASSRATIO\endcsname{\reviewed{0.38}}
\expandafter\def\csname GW251016_125505_MBTAMASSRATIO\endcsname{\reviewed{\text{--}}}
\expandafter\def\csname GW251018_152547_MBTAMASSRATIO\endcsname{\reviewed{0.14}}
\expandafter\def\csname GW251021_032215_MBTAMASSRATIO\endcsname{\reviewed{0.34}}
\expandafter\def\csname GW251026_211605_MBTAMASSRATIO\endcsname{\reviewed{0.46}}
\expandafter\def\csname GW251031_185915_MBTAMASSRATIO\endcsname{\reviewed{0.49}}
\expandafter\def\csname GW251103_220526_MBTAMASSRATIO\endcsname{\reviewed{0.36}}
\expandafter\def\csname GW251105_125919_MBTAMASSRATIO\endcsname{\reviewed{0.35}}
\expandafter\def\csname GW251108_103243_MBTAMASSRATIO\endcsname{\reviewed{0.36}}
\expandafter\def\csname GW251108_173726_MBTAMASSRATIO\endcsname{\reviewed{\text{--}}}
\expandafter\def\csname GW251108_191328_MBTAMASSRATIO\endcsname{\reviewed{0.73}}
\expandafter\def\csname GW251110_054357_MBTAMASSRATIO\endcsname{\reviewed{0.71}}
\expandafter\def\csname GW251116_232221_MBTAMASSRATIO\endcsname{\reviewed{0.92}}
\expandafter\def\csname GW251117_213833_MBTAMASSRATIO\endcsname{\reviewed{0.45}}

\expandafter\def\csname GW250129_035022_MBTACHIRPMASS\endcsname{\reviewed{\text{--}}}
\expandafter\def\csname GW250129_170803_MBTACHIRPMASS\endcsname{\reviewed{\text{--}}}
\expandafter\def\csname GW250131_031041_MBTACHIRPMASS\endcsname{\reviewed{\text{--}}}
\expandafter\def\csname GW250202_184902_MBTACHIRPMASS\endcsname{\reviewed{39.94}}
\expandafter\def\csname GW250204_052240_MBTACHIRPMASS\endcsname{\reviewed{58.80}}
\expandafter\def\csname GW250204_055259_MBTACHIRPMASS\endcsname{\reviewed{24.94}}
\expandafter\def\csname GW250205_103541_MBTACHIRPMASS\endcsname{\reviewed{10.25}}
\expandafter\def\csname GW250205_215215_MBTACHIRPMASS\endcsname{\reviewed{31.60}}
\expandafter\def\csname GW250206_212530_MBTACHIRPMASS\endcsname{\reviewed{1.99}}
\expandafter\def\csname GW250207_115645_MBTACHIRPMASS\endcsname{\reviewed{29.50}}
\expandafter\def\csname GW250207_160944_MBTACHIRPMASS\endcsname{\reviewed{56.90}}
\expandafter\def\csname GW250208_035106_MBTACHIRPMASS\endcsname{\reviewed{41.73}}
\expandafter\def\csname GW250208_112702_MBTACHIRPMASS\endcsname{\reviewed{43.08}}
\expandafter\def\csname GW250209_211438_MBTACHIRPMASS\endcsname{\reviewed{34.39}}
\expandafter\def\csname GW250210_123213_MBTACHIRPMASS\endcsname{\reviewed{\text{--}}}
\expandafter\def\csname GW250211_022546_MBTACHIRPMASS\endcsname{\reviewed{11.13}}
\expandafter\def\csname GW250211_043543_MBTACHIRPMASS\endcsname{\reviewed{31.60}}
\expandafter\def\csname GW250213_151127_MBTACHIRPMASS\endcsname{\reviewed{9.83}}
\expandafter\def\csname GW250226_224838_MBTACHIRPMASS\endcsname{\reviewed{49.05}}
\expandafter\def\csname GW250227_001245_MBTACHIRPMASS\endcsname{\reviewed{35.27}}
\expandafter\def\csname GW250228_013839_MBTACHIRPMASS\endcsname{\reviewed{\text{--}}}
\expandafter\def\csname GW250304_014131_MBTACHIRPMASS\endcsname{\reviewed{17.96}}
\expandafter\def\csname GW250304_062245_MBTACHIRPMASS\endcsname{\reviewed{15.81}}
\expandafter\def\csname GW250313_022623_MBTACHIRPMASS\endcsname{\reviewed{\text{--}}}
\expandafter\def\csname GW250315_015805_MBTACHIRPMASS\endcsname{\reviewed{\text{--}}}
\expandafter\def\csname GW250319_062536_MBTACHIRPMASS\endcsname{\reviewed{58.80}}
\expandafter\def\csname GW250319_125814_MBTACHIRPMASS\endcsname{\reviewed{36.22}}
\expandafter\def\csname GW250321_024326_MBTACHIRPMASS\endcsname{\reviewed{53.77}}
\expandafter\def\csname GW250326_015406_MBTACHIRPMASS\endcsname{\reviewed{47.11}}
\expandafter\def\csname GW250327_015331_MBTACHIRPMASS\endcsname{\reviewed{12.25}}
\expandafter\def\csname GW250328_054027_MBTACHIRPMASS\endcsname{\reviewed{8.95}}
\expandafter\def\csname GW250331_013448_MBTACHIRPMASS\endcsname{\reviewed{21.27}}
\expandafter\def\csname GW250619_203353_MBTACHIRPMASS\endcsname{\reviewed{\text{--}}}
\expandafter\def\csname GW250628_182319_MBTACHIRPMASS\endcsname{\reviewed{10.50}}
\expandafter\def\csname GW250629_055036_MBTACHIRPMASS\endcsname{\reviewed{27.07}}
\expandafter\def\csname GW250629_121304_MBTACHIRPMASS\endcsname{\reviewed{36.09}}
\expandafter\def\csname GW250701_203440_MBTACHIRPMASS\endcsname{\reviewed{33.64}}
\expandafter\def\csname GW250701_231746_MBTACHIRPMASS\endcsname{\reviewed{23.81}}
\expandafter\def\csname GW250702_133200_MBTACHIRPMASS\endcsname{\reviewed{29.99}}
\expandafter\def\csname GW250704_043048_MBTACHIRPMASS\endcsname{\reviewed{9.17}}
\expandafter\def\csname GW250704_132820_MBTACHIRPMASS\endcsname{\reviewed{73.67}}
\expandafter\def\csname GW250705_162956_MBTACHIRPMASS\endcsname{\reviewed{12.95}}
\expandafter\def\csname GW250711_032725_MBTACHIRPMASS\endcsname{\reviewed{36.09}}
\expandafter\def\csname GW250711_064646_MBTACHIRPMASS\endcsname{\reviewed{\text{--}}}
\expandafter\def\csname GW250712_142532_MBTACHIRPMASS\endcsname{\reviewed{32.88}}
\expandafter\def\csname GW250717_090104_MBTACHIRPMASS\endcsname{\reviewed{56.86}}
\expandafter\def\csname GW250725_040944_MBTACHIRPMASS\endcsname{\reviewed{13.52}}
\expandafter\def\csname GW250725_042050_MBTACHIRPMASS\endcsname{\reviewed{25.99}}
\expandafter\def\csname GW250726_082815_MBTACHIRPMASS\endcsname{\reviewed{56.90}}
\expandafter\def\csname GW250727_180329_MBTACHIRPMASS\endcsname{\reviewed{30.37}}
\expandafter\def\csname GW250727_200148_MBTACHIRPMASS\endcsname{\reviewed{37.31}}
\expandafter\def\csname GW250727_220426_MBTACHIRPMASS\endcsname{\reviewed{41.59}}
\expandafter\def\csname GW250802_202512_MBTACHIRPMASS\endcsname{\reviewed{37.69}}
\expandafter\def\csname GW250802_223937_MBTACHIRPMASS\endcsname{\reviewed{20.03}}
\expandafter\def\csname GW250804_005531_MBTACHIRPMASS\endcsname{\reviewed{\text{--}}}
\expandafter\def\csname GW250805_134908_MBTACHIRPMASS\endcsname{\reviewed{48.20}}
\expandafter\def\csname GW250806_074831_MBTACHIRPMASS\endcsname{\reviewed{\text{--}}}
\expandafter\def\csname GW250810_024336_MBTACHIRPMASS\endcsname{\reviewed{27.02}}
\expandafter\def\csname GW250810_091103_MBTACHIRPMASS\endcsname{\reviewed{\text{--}}}
\expandafter\def\csname GW250810_142357_MBTACHIRPMASS\endcsname{\reviewed{8.73}}
\expandafter\def\csname GW250813_021200_MBTACHIRPMASS\endcsname{\reviewed{28.94}}
\expandafter\def\csname GW250815_155141_MBTACHIRPMASS\endcsname{\reviewed{\text{--}}}
\expandafter\def\csname GW250816_090243_MBTACHIRPMASS\endcsname{\reviewed{\text{--}}}
\expandafter\def\csname GW250818_020858_MBTACHIRPMASS\endcsname{\reviewed{13.39}}
\expandafter\def\csname GW250827_012757_MBTACHIRPMASS\endcsname{\reviewed{37.31}}
\expandafter\def\csname GW250827_224940_MBTACHIRPMASS\endcsname{\reviewed{12.45}}
\expandafter\def\csname GW250830_032709_MBTACHIRPMASS\endcsname{\reviewed{58.80}}
\expandafter\def\csname GW250830_102418_MBTACHIRPMASS\endcsname{\reviewed{8.74}}
\expandafter\def\csname GW250901_185941_MBTACHIRPMASS\endcsname{\reviewed{20.99}}
\expandafter\def\csname GW250903_191818_MBTACHIRPMASS\endcsname{\reviewed{22.97}}
\expandafter\def\csname GW250904_033307_MBTACHIRPMASS\endcsname{\reviewed{30.37}}
\expandafter\def\csname GW250904_102208_MBTACHIRPMASS\endcsname{\reviewed{43.37}}
\expandafter\def\csname GW250904_134952_MBTACHIRPMASS\endcsname{\reviewed{25.78}}
\expandafter\def\csname GW250906_122359_MBTACHIRPMASS\endcsname{\reviewed{9.41}}
\expandafter\def\csname GW250908_143428_MBTACHIRPMASS\endcsname{\reviewed{13.06}}
\expandafter\def\csname GW250911_074639_MBTACHIRPMASS\endcsname{\reviewed{9.76}}
\expandafter\def\csname GW250912_064008_MBTACHIRPMASS\endcsname{\reviewed{79.12}}
\expandafter\def\csname GW250912_200417_MBTACHIRPMASS\endcsname{\reviewed{\text{--}}}
\expandafter\def\csname GW250917_132154_MBTACHIRPMASS\endcsname{\reviewed{9.38}}
\expandafter\def\csname GW250926_021111_MBTACHIRPMASS\endcsname{\reviewed{46.48}}
\expandafter\def\csname GW250927_152448_MBTACHIRPMASS\endcsname{\reviewed{\text{--}}}
\expandafter\def\csname GW250927_173041_MBTACHIRPMASS\endcsname{\reviewed{27.41}}
\expandafter\def\csname GW250929_002732_MBTACHIRPMASS\endcsname{\reviewed{38.59}}
\expandafter\def\csname GW250929_024108_MBTACHIRPMASS\endcsname{\reviewed{19.05}}
\expandafter\def\csname GW251006_233717_MBTACHIRPMASS\endcsname{\reviewed{10.11}}
\expandafter\def\csname GW251007_073016_MBTACHIRPMASS\endcsname{\reviewed{11.21}}
\expandafter\def\csname GW251013_024414_MBTACHIRPMASS\endcsname{\reviewed{62.15}}
\expandafter\def\csname GW251014_113323_MBTACHIRPMASS\endcsname{\reviewed{12.82}}
\expandafter\def\csname GW251016_125505_MBTACHIRPMASS\endcsname{\reviewed{\text{--}}}
\expandafter\def\csname GW251018_152547_MBTACHIRPMASS\endcsname{\reviewed{35.24}}
\expandafter\def\csname GW251021_032215_MBTACHIRPMASS\endcsname{\reviewed{73.67}}
\expandafter\def\csname GW251026_211605_MBTACHIRPMASS\endcsname{\reviewed{10.52}}
\expandafter\def\csname GW251031_185915_MBTACHIRPMASS\endcsname{\reviewed{59.14}}
\expandafter\def\csname GW251103_220526_MBTACHIRPMASS\endcsname{\reviewed{18.84}}
\expandafter\def\csname GW251105_125919_MBTACHIRPMASS\endcsname{\reviewed{37.22}}
\expandafter\def\csname GW251108_103243_MBTACHIRPMASS\endcsname{\reviewed{10.33}}
\expandafter\def\csname GW251108_173726_MBTACHIRPMASS\endcsname{\reviewed{\text{--}}}
\expandafter\def\csname GW251108_191328_MBTACHIRPMASS\endcsname{\reviewed{46.38}}
\expandafter\def\csname GW251110_054357_MBTACHIRPMASS\endcsname{\reviewed{29.50}}
\expandafter\def\csname GW251116_232221_MBTACHIRPMASS\endcsname{\reviewed{36.22}}
\expandafter\def\csname GW251117_213833_MBTACHIRPMASS\endcsname{\reviewed{38.57}}

\expandafter\def\csname GW250129_035022_PYCBCMASSONE\endcsname{\reviewed{\text{--}}}
\expandafter\def\csname GW250129_170803_PYCBCMASSONE\endcsname{\reviewed{\text{--}}}
\expandafter\def\csname GW250131_031041_PYCBCMASSONE\endcsname{\reviewed{31.96}}
\expandafter\def\csname GW250202_184902_PYCBCMASSONE\endcsname{\reviewed{63.18}}
\expandafter\def\csname GW250204_052240_PYCBCMASSONE\endcsname{\reviewed{94.92}}
\expandafter\def\csname GW250204_055259_PYCBCMASSONE\endcsname{\reviewed{41.88}}
\expandafter\def\csname GW250205_103541_PYCBCMASSONE\endcsname{\reviewed{15.15}}
\expandafter\def\csname GW250205_215215_PYCBCMASSONE\endcsname{\reviewed{46.49}}
\expandafter\def\csname GW250206_212530_PYCBCMASSONE\endcsname{\reviewed{\text{--}}}
\expandafter\def\csname GW250207_115645_PYCBCMASSONE\endcsname{\reviewed{33.24}}
\expandafter\def\csname GW250207_160944_PYCBCMASSONE\endcsname{\reviewed{74.30}}
\expandafter\def\csname GW250208_035106_PYCBCMASSONE\endcsname{\reviewed{\text{--}}}
\expandafter\def\csname GW250208_112702_PYCBCMASSONE\endcsname{\reviewed{\text{--}}}
\expandafter\def\csname GW250209_211438_PYCBCMASSONE\endcsname{\reviewed{63.18}}
\expandafter\def\csname GW250210_123213_PYCBCMASSONE\endcsname{\reviewed{\text{--}}}
\expandafter\def\csname GW250211_022546_PYCBCMASSONE\endcsname{\reviewed{22.69}}
\expandafter\def\csname GW250211_043543_PYCBCMASSONE\endcsname{\reviewed{50.03}}
\expandafter\def\csname GW250213_151127_PYCBCMASSONE\endcsname{\reviewed{14.76}}
\expandafter\def\csname GW250226_224838_PYCBCMASSONE\endcsname{\reviewed{62.39}}
\expandafter\def\csname GW250227_001245_PYCBCMASSONE\endcsname{\reviewed{58.98}}
\expandafter\def\csname GW250228_013839_PYCBCMASSONE\endcsname{\reviewed{50.03}}
\expandafter\def\csname GW250304_014131_PYCBCMASSONE\endcsname{\reviewed{23.10}}
\expandafter\def\csname GW250304_062245_PYCBCMASSONE\endcsname{\reviewed{27.07}}
\expandafter\def\csname GW250313_022623_PYCBCMASSONE\endcsname{\reviewed{38.02}}
\expandafter\def\csname GW250315_015805_PYCBCMASSONE\endcsname{\reviewed{\text{--}}}
\expandafter\def\csname GW250319_062536_PYCBCMASSONE\endcsname{\reviewed{\text{--}}}
\expandafter\def\csname GW250319_125814_PYCBCMASSONE\endcsname{\reviewed{46.49}}
\expandafter\def\csname GW250321_024326_PYCBCMASSONE\endcsname{\reviewed{\text{--}}}
\expandafter\def\csname GW250326_015406_PYCBCMASSONE\endcsname{\reviewed{63.18}}
\expandafter\def\csname GW250327_015331_PYCBCMASSONE\endcsname{\reviewed{21.44}}
\expandafter\def\csname GW250328_054027_PYCBCMASSONE\endcsname{\reviewed{19.76}}
\expandafter\def\csname GW250331_013448_PYCBCMASSONE\endcsname{\reviewed{29.43}}
\expandafter\def\csname GW250619_203353_PYCBCMASSONE\endcsname{\reviewed{\text{--}}}
\expandafter\def\csname GW250628_182319_PYCBCMASSONE\endcsname{\reviewed{14.18}}
\expandafter\def\csname GW250629_055036_PYCBCMASSONE\endcsname{\reviewed{149.93}}
\expandafter\def\csname GW250629_121304_PYCBCMASSONE\endcsname{\reviewed{74.30}}
\expandafter\def\csname GW250701_203440_PYCBCMASSONE\endcsname{\reviewed{34.96}}
\expandafter\def\csname GW250701_231746_PYCBCMASSONE\endcsname{\reviewed{49.17}}
\expandafter\def\csname GW250702_133200_PYCBCMASSONE\endcsname{\reviewed{74.30}}
\expandafter\def\csname GW250704_043048_PYCBCMASSONE\endcsname{\reviewed{12.63}}
\expandafter\def\csname GW250704_132820_PYCBCMASSONE\endcsname{\reviewed{74.30}}
\expandafter\def\csname GW250705_162956_PYCBCMASSONE\endcsname{\reviewed{16.50}}
\expandafter\def\csname GW250711_032725_PYCBCMASSONE\endcsname{\reviewed{74.30}}
\expandafter\def\csname GW250711_064646_PYCBCMASSONE\endcsname{\reviewed{\text{--}}}
\expandafter\def\csname GW250712_142532_PYCBCMASSONE\endcsname{\reviewed{69.17}}
\expandafter\def\csname GW250717_090104_PYCBCMASSONE\endcsname{\reviewed{74.30}}
\expandafter\def\csname GW250725_040944_PYCBCMASSONE\endcsname{\reviewed{32.81}}
\expandafter\def\csname GW250725_042050_PYCBCMASSONE\endcsname{\reviewed{41.88}}
\expandafter\def\csname GW250726_082815_PYCBCMASSONE\endcsname{\reviewed{74.30}}
\expandafter\def\csname GW250727_180329_PYCBCMASSONE\endcsname{\reviewed{46.99}}
\expandafter\def\csname GW250727_200148_PYCBCMASSONE\endcsname{\reviewed{50.03}}
\expandafter\def\csname GW250727_220426_PYCBCMASSONE\endcsname{\reviewed{54.89}}
\expandafter\def\csname GW250802_202512_PYCBCMASSONE\endcsname{\reviewed{92.04}}
\expandafter\def\csname GW250802_223937_PYCBCMASSONE\endcsname{\reviewed{94.92}}
\expandafter\def\csname GW250804_005531_PYCBCMASSONE\endcsname{\reviewed{4.53}}
\expandafter\def\csname GW250805_134908_PYCBCMASSONE\endcsname{\reviewed{\text{--}}}
\expandafter\def\csname GW250806_074831_PYCBCMASSONE\endcsname{\reviewed{62.39}}
\expandafter\def\csname GW250810_024336_PYCBCMASSONE\endcsname{\reviewed{63.18}}
\expandafter\def\csname GW250810_091103_PYCBCMASSONE\endcsname{\reviewed{43.64}}
\expandafter\def\csname GW250810_142357_PYCBCMASSONE\endcsname{\reviewed{18.83}}
\expandafter\def\csname GW250813_021200_PYCBCMASSONE\endcsname{\reviewed{41.16}}
\expandafter\def\csname GW250815_155141_PYCBCMASSONE\endcsname{\reviewed{\text{--}}}
\expandafter\def\csname GW250816_090243_PYCBCMASSONE\endcsname{\reviewed{74.30}}
\expandafter\def\csname GW250818_020858_PYCBCMASSONE\endcsname{\reviewed{20.30}}
\expandafter\def\csname GW250827_012757_PYCBCMASSONE\endcsname{\reviewed{50.03}}
\expandafter\def\csname GW250827_224940_PYCBCMASSONE\endcsname{\reviewed{21.76}}
\expandafter\def\csname GW250830_032709_PYCBCMASSONE\endcsname{\reviewed{94.92}}
\expandafter\def\csname GW250830_102418_PYCBCMASSONE\endcsname{\reviewed{16.38}}
\expandafter\def\csname GW250901_185941_PYCBCMASSONE\endcsname{\reviewed{28.85}}
\expandafter\def\csname GW250903_191818_PYCBCMASSONE\endcsname{\reviewed{32.20}}
\expandafter\def\csname GW250904_033307_PYCBCMASSONE\endcsname{\reviewed{39.48}}
\expandafter\def\csname GW250904_102208_PYCBCMASSONE\endcsname{\reviewed{62.39}}
\expandafter\def\csname GW250904_134952_PYCBCMASSONE\endcsname{\reviewed{37.65}}
\expandafter\def\csname GW250906_122359_PYCBCMASSONE\endcsname{\reviewed{13.44}}
\expandafter\def\csname GW250908_143428_PYCBCMASSONE\endcsname{\reviewed{14.78}}
\expandafter\def\csname GW250911_074639_PYCBCMASSONE\endcsname{\reviewed{15.28}}
\expandafter\def\csname GW250912_064008_PYCBCMASSONE\endcsname{\reviewed{94.92}}
\expandafter\def\csname GW250912_200417_PYCBCMASSONE\endcsname{\reviewed{50.03}}
\expandafter\def\csname GW250917_132154_PYCBCMASSONE\endcsname{\reviewed{16.27}}
\expandafter\def\csname GW250926_021111_PYCBCMASSONE\endcsname{\reviewed{63.18}}
\expandafter\def\csname GW250927_152448_PYCBCMASSONE\endcsname{\reviewed{94.92}}
\expandafter\def\csname GW250927_173041_PYCBCMASSONE\endcsname{\reviewed{74.30}}
\expandafter\def\csname GW250929_002732_PYCBCMASSONE\endcsname{\reviewed{63.18}}
\expandafter\def\csname GW250929_024108_PYCBCMASSONE\endcsname{\reviewed{63.18}}
\expandafter\def\csname GW251006_233717_PYCBCMASSONE\endcsname{\reviewed{15.10}}
\expandafter\def\csname GW251007_073016_PYCBCMASSONE\endcsname{\reviewed{\text{--}}}
\expandafter\def\csname GW251013_024414_PYCBCMASSONE\endcsname{\reviewed{120.90}}
\expandafter\def\csname GW251014_113323_PYCBCMASSONE\endcsname{\reviewed{20.77}}
\expandafter\def\csname GW251016_125505_PYCBCMASSONE\endcsname{\reviewed{\text{--}}}
\expandafter\def\csname GW251018_152547_PYCBCMASSONE\endcsname{\reviewed{94.92}}
\expandafter\def\csname GW251021_032215_PYCBCMASSONE\endcsname{\reviewed{140.84}}
\expandafter\def\csname GW251026_211605_PYCBCMASSONE\endcsname{\reviewed{18.09}}
\expandafter\def\csname GW251031_185915_PYCBCMASSONE\endcsname{\reviewed{94.92}}
\expandafter\def\csname GW251103_220526_PYCBCMASSONE\endcsname{\reviewed{43.04}}
\expandafter\def\csname GW251105_125919_PYCBCMASSONE\endcsname{\reviewed{62.39}}
\expandafter\def\csname GW251108_103243_PYCBCMASSONE\endcsname{\reviewed{14.18}}
\expandafter\def\csname GW251108_173726_PYCBCMASSONE\endcsname{\reviewed{\text{--}}}
\expandafter\def\csname GW251108_191328_PYCBCMASSONE\endcsname{\reviewed{58.98}}
\expandafter\def\csname GW251110_054357_PYCBCMASSONE\endcsname{\reviewed{46.92}}
\expandafter\def\csname GW251116_232221_PYCBCMASSONE\endcsname{\reviewed{46.49}}
\expandafter\def\csname GW251117_213833_PYCBCMASSONE\endcsname{\reviewed{63.18}}

\expandafter\def\csname GW250129_035022_PYCBCMASSTWO\endcsname{\reviewed{\text{--}}}
\expandafter\def\csname GW250129_170803_PYCBCMASSTWO\endcsname{\reviewed{\text{--}}}
\expandafter\def\csname GW250131_031041_PYCBCMASSTWO\endcsname{\reviewed{25.39}}
\expandafter\def\csname GW250202_184902_PYCBCMASSTWO\endcsname{\reviewed{54.73}}
\expandafter\def\csname GW250204_052240_PYCBCMASSTWO\endcsname{\reviewed{86.22}}
\expandafter\def\csname GW250204_055259_PYCBCMASSTWO\endcsname{\reviewed{24.44}}
\expandafter\def\csname GW250205_103541_PYCBCMASSTWO\endcsname{\reviewed{9.05}}
\expandafter\def\csname GW250205_215215_PYCBCMASSTWO\endcsname{\reviewed{32.16}}
\expandafter\def\csname GW250206_212530_PYCBCMASSTWO\endcsname{\reviewed{\text{--}}}
\expandafter\def\csname GW250207_115645_PYCBCMASSTWO\endcsname{\reviewed{27.92}}
\expandafter\def\csname GW250207_160944_PYCBCMASSTWO\endcsname{\reviewed{69.64}}
\expandafter\def\csname GW250208_035106_PYCBCMASSTWO\endcsname{\reviewed{\text{--}}}
\expandafter\def\csname GW250208_112702_PYCBCMASSTWO\endcsname{\reviewed{\text{--}}}
\expandafter\def\csname GW250209_211438_PYCBCMASSTWO\endcsname{\reviewed{54.73}}
\expandafter\def\csname GW250210_123213_PYCBCMASSTWO\endcsname{\reviewed{\text{--}}}
\expandafter\def\csname GW250211_022546_PYCBCMASSTWO\endcsname{\reviewed{7.59}}
\expandafter\def\csname GW250211_043543_PYCBCMASSTWO\endcsname{\reviewed{39.60}}
\expandafter\def\csname GW250213_151127_PYCBCMASSTWO\endcsname{\reviewed{8.70}}
\expandafter\def\csname GW250226_224838_PYCBCMASSTWO\endcsname{\reviewed{44.37}}
\expandafter\def\csname GW250227_001245_PYCBCMASSTWO\endcsname{\reviewed{32.48}}
\expandafter\def\csname GW250228_013839_PYCBCMASSTWO\endcsname{\reviewed{39.60}}
\expandafter\def\csname GW250304_014131_PYCBCMASSTWO\endcsname{\reviewed{22.03}}
\expandafter\def\csname GW250304_062245_PYCBCMASSTWO\endcsname{\reviewed{16.59}}
\expandafter\def\csname GW250313_022623_PYCBCMASSTWO\endcsname{\reviewed{20.47}}
\expandafter\def\csname GW250315_015805_PYCBCMASSTWO\endcsname{\reviewed{\text{--}}}
\expandafter\def\csname GW250319_062536_PYCBCMASSTWO\endcsname{\reviewed{\text{--}}}
\expandafter\def\csname GW250319_125814_PYCBCMASSTWO\endcsname{\reviewed{32.16}}
\expandafter\def\csname GW250321_024326_PYCBCMASSTWO\endcsname{\reviewed{\text{--}}}
\expandafter\def\csname GW250326_015406_PYCBCMASSTWO\endcsname{\reviewed{54.73}}
\expandafter\def\csname GW250327_015331_PYCBCMASSTWO\endcsname{\reviewed{9.51}}
\expandafter\def\csname GW250328_054027_PYCBCMASSTWO\endcsname{\reviewed{5.72}}
\expandafter\def\csname GW250331_013448_PYCBCMASSTWO\endcsname{\reviewed{19.02}}
\expandafter\def\csname GW250619_203353_PYCBCMASSTWO\endcsname{\reviewed{\text{--}}}
\expandafter\def\csname GW250628_182319_PYCBCMASSTWO\endcsname{\reviewed{10.16}}
\expandafter\def\csname GW250629_055036_PYCBCMASSTWO\endcsname{\reviewed{3.82}}
\expandafter\def\csname GW250629_121304_PYCBCMASSTWO\endcsname{\reviewed{69.64}}
\expandafter\def\csname GW250701_203440_PYCBCMASSTWO\endcsname{\reviewed{29.41}}
\expandafter\def\csname GW250701_231746_PYCBCMASSTWO\endcsname{\reviewed{15.20}}
\expandafter\def\csname GW250702_133200_PYCBCMASSTWO\endcsname{\reviewed{69.64}}
\expandafter\def\csname GW250704_043048_PYCBCMASSTWO\endcsname{\reviewed{8.63}}
\expandafter\def\csname GW250704_132820_PYCBCMASSTWO\endcsname{\reviewed{69.64}}
\expandafter\def\csname GW250705_162956_PYCBCMASSTWO\endcsname{\reviewed{12.68}}
\expandafter\def\csname GW250711_032725_PYCBCMASSTWO\endcsname{\reviewed{69.64}}
\expandafter\def\csname GW250711_064646_PYCBCMASSTWO\endcsname{\reviewed{\text{--}}}
\expandafter\def\csname GW250712_142532_PYCBCMASSTWO\endcsname{\reviewed{37.82}}
\expandafter\def\csname GW250717_090104_PYCBCMASSTWO\endcsname{\reviewed{69.64}}
\expandafter\def\csname GW250725_040944_PYCBCMASSTWO\endcsname{\reviewed{9.64}}
\expandafter\def\csname GW250725_042050_PYCBCMASSTWO\endcsname{\reviewed{24.44}}
\expandafter\def\csname GW250726_082815_PYCBCMASSTWO\endcsname{\reviewed{69.64}}
\expandafter\def\csname GW250727_180329_PYCBCMASSTWO\endcsname{\reviewed{25.60}}
\expandafter\def\csname GW250727_200148_PYCBCMASSTWO\endcsname{\reviewed{39.60}}
\expandafter\def\csname GW250727_220426_PYCBCMASSTWO\endcsname{\reviewed{50.23}}
\expandafter\def\csname GW250802_202512_PYCBCMASSTWO\endcsname{\reviewed{24.48}}
\expandafter\def\csname GW250802_223937_PYCBCMASSTWO\endcsname{\reviewed{86.22}}
\expandafter\def\csname GW250804_005531_PYCBCMASSTWO\endcsname{\reviewed{2.95}}
\expandafter\def\csname GW250805_134908_PYCBCMASSTWO\endcsname{\reviewed{\text{--}}}
\expandafter\def\csname GW250806_074831_PYCBCMASSTWO\endcsname{\reviewed{44.37}}
\expandafter\def\csname GW250810_024336_PYCBCMASSTWO\endcsname{\reviewed{54.73}}
\expandafter\def\csname GW250810_091103_PYCBCMASSTWO\endcsname{\reviewed{30.75}}
\expandafter\def\csname GW250810_142357_PYCBCMASSTWO\endcsname{\reviewed{5.61}}
\expandafter\def\csname GW250813_021200_PYCBCMASSTWO\endcsname{\reviewed{25.70}}
\expandafter\def\csname GW250815_155141_PYCBCMASSTWO\endcsname{\reviewed{\text{--}}}
\expandafter\def\csname GW250816_090243_PYCBCMASSTWO\endcsname{\reviewed{69.64}}
\expandafter\def\csname GW250818_020858_PYCBCMASSTWO\endcsname{\reviewed{12.24}}
\expandafter\def\csname GW250827_012757_PYCBCMASSTWO\endcsname{\reviewed{39.60}}
\expandafter\def\csname GW250827_224940_PYCBCMASSTWO\endcsname{\reviewed{9.83}}
\expandafter\def\csname GW250830_032709_PYCBCMASSTWO\endcsname{\reviewed{86.22}}
\expandafter\def\csname GW250830_102418_PYCBCMASSTWO\endcsname{\reviewed{6.42}}
\expandafter\def\csname GW250901_185941_PYCBCMASSTWO\endcsname{\reviewed{21.85}}
\expandafter\def\csname GW250903_191818_PYCBCMASSTWO\endcsname{\reviewed{21.62}}
\expandafter\def\csname GW250904_033307_PYCBCMASSTWO\endcsname{\reviewed{34.34}}
\expandafter\def\csname GW250904_102208_PYCBCMASSTWO\endcsname{\reviewed{44.37}}
\expandafter\def\csname GW250904_134952_PYCBCMASSTWO\endcsname{\reviewed{24.44}}
\expandafter\def\csname GW250906_122359_PYCBCMASSTWO\endcsname{\reviewed{8.80}}
\expandafter\def\csname GW250908_143428_PYCBCMASSTWO\endcsname{\reviewed{14.01}}
\expandafter\def\csname GW250911_074639_PYCBCMASSTWO\endcsname{\reviewed{8.37}}
\expandafter\def\csname GW250912_064008_PYCBCMASSTWO\endcsname{\reviewed{86.22}}
\expandafter\def\csname GW250912_200417_PYCBCMASSTWO\endcsname{\reviewed{39.60}}
\expandafter\def\csname GW250917_132154_PYCBCMASSTWO\endcsname{\reviewed{7.40}}
\expandafter\def\csname GW250926_021111_PYCBCMASSTWO\endcsname{\reviewed{54.73}}
\expandafter\def\csname GW250927_152448_PYCBCMASSTWO\endcsname{\reviewed{86.22}}
\expandafter\def\csname GW250927_173041_PYCBCMASSTWO\endcsname{\reviewed{69.64}}
\expandafter\def\csname GW250929_002732_PYCBCMASSTWO\endcsname{\reviewed{54.73}}
\expandafter\def\csname GW250929_024108_PYCBCMASSTWO\endcsname{\reviewed{54.73}}
\expandafter\def\csname GW251006_233717_PYCBCMASSTWO\endcsname{\reviewed{8.98}}
\expandafter\def\csname GW251007_073016_PYCBCMASSTWO\endcsname{\reviewed{\text{--}}}
\expandafter\def\csname GW251013_024414_PYCBCMASSTWO\endcsname{\reviewed{45.39}}
\expandafter\def\csname GW251014_113323_PYCBCMASSTWO\endcsname{\reviewed{10.73}}
\expandafter\def\csname GW251016_125505_PYCBCMASSTWO\endcsname{\reviewed{\text{--}}}
\expandafter\def\csname GW251018_152547_PYCBCMASSTWO\endcsname{\reviewed{86.22}}
\expandafter\def\csname GW251021_032215_PYCBCMASSTWO\endcsname{\reviewed{65.97}}
\expandafter\def\csname GW251026_211605_PYCBCMASSTWO\endcsname{\reviewed{8.26}}
\expandafter\def\csname GW251031_185915_PYCBCMASSTWO\endcsname{\reviewed{86.22}}
\expandafter\def\csname GW251103_220526_PYCBCMASSTWO\endcsname{\reviewed{18.86}}
\expandafter\def\csname GW251105_125919_PYCBCMASSTWO\endcsname{\reviewed{44.37}}
\expandafter\def\csname GW251108_103243_PYCBCMASSTWO\endcsname{\reviewed{10.16}}
\expandafter\def\csname GW251108_173726_PYCBCMASSTWO\endcsname{\reviewed{\text{--}}}
\expandafter\def\csname GW251108_191328_PYCBCMASSTWO\endcsname{\reviewed{32.48}}
\expandafter\def\csname GW251110_054357_PYCBCMASSTWO\endcsname{\reviewed{29.49}}
\expandafter\def\csname GW251116_232221_PYCBCMASSTWO\endcsname{\reviewed{32.16}}
\expandafter\def\csname GW251117_213833_PYCBCMASSTWO\endcsname{\reviewed{54.73}}

\expandafter\def\csname GW250129_035022_PYCBCMASSRATIO\endcsname{\reviewed{\text{--}}}
\expandafter\def\csname GW250129_170803_PYCBCMASSRATIO\endcsname{\reviewed{\text{--}}}
\expandafter\def\csname GW250131_031041_PYCBCMASSRATIO\endcsname{\reviewed{0.79}}
\expandafter\def\csname GW250202_184902_PYCBCMASSRATIO\endcsname{\reviewed{0.87}}
\expandafter\def\csname GW250204_052240_PYCBCMASSRATIO\endcsname{\reviewed{0.91}}
\expandafter\def\csname GW250204_055259_PYCBCMASSRATIO\endcsname{\reviewed{0.58}}
\expandafter\def\csname GW250205_103541_PYCBCMASSRATIO\endcsname{\reviewed{0.60}}
\expandafter\def\csname GW250205_215215_PYCBCMASSRATIO\endcsname{\reviewed{0.69}}
\expandafter\def\csname GW250206_212530_PYCBCMASSRATIO\endcsname{\reviewed{\text{--}}}
\expandafter\def\csname GW250207_115645_PYCBCMASSRATIO\endcsname{\reviewed{0.84}}
\expandafter\def\csname GW250207_160944_PYCBCMASSRATIO\endcsname{\reviewed{0.94}}
\expandafter\def\csname GW250208_035106_PYCBCMASSRATIO\endcsname{\reviewed{\text{--}}}
\expandafter\def\csname GW250208_112702_PYCBCMASSRATIO\endcsname{\reviewed{\text{--}}}
\expandafter\def\csname GW250209_211438_PYCBCMASSRATIO\endcsname{\reviewed{0.87}}
\expandafter\def\csname GW250210_123213_PYCBCMASSRATIO\endcsname{\reviewed{\text{--}}}
\expandafter\def\csname GW250211_022546_PYCBCMASSRATIO\endcsname{\reviewed{0.33}}
\expandafter\def\csname GW250211_043543_PYCBCMASSRATIO\endcsname{\reviewed{0.79}}
\expandafter\def\csname GW250213_151127_PYCBCMASSRATIO\endcsname{\reviewed{0.59}}
\expandafter\def\csname GW250226_224838_PYCBCMASSRATIO\endcsname{\reviewed{0.71}}
\expandafter\def\csname GW250227_001245_PYCBCMASSRATIO\endcsname{\reviewed{0.55}}
\expandafter\def\csname GW250228_013839_PYCBCMASSRATIO\endcsname{\reviewed{0.79}}
\expandafter\def\csname GW250304_014131_PYCBCMASSRATIO\endcsname{\reviewed{0.95}}
\expandafter\def\csname GW250304_062245_PYCBCMASSRATIO\endcsname{\reviewed{0.61}}
\expandafter\def\csname GW250313_022623_PYCBCMASSRATIO\endcsname{\reviewed{0.54}}
\expandafter\def\csname GW250315_015805_PYCBCMASSRATIO\endcsname{\reviewed{\text{--}}}
\expandafter\def\csname GW250319_062536_PYCBCMASSRATIO\endcsname{\reviewed{\text{--}}}
\expandafter\def\csname GW250319_125814_PYCBCMASSRATIO\endcsname{\reviewed{0.69}}
\expandafter\def\csname GW250321_024326_PYCBCMASSRATIO\endcsname{\reviewed{\text{--}}}
\expandafter\def\csname GW250326_015406_PYCBCMASSRATIO\endcsname{\reviewed{0.87}}
\expandafter\def\csname GW250327_015331_PYCBCMASSRATIO\endcsname{\reviewed{0.44}}
\expandafter\def\csname GW250328_054027_PYCBCMASSRATIO\endcsname{\reviewed{0.29}}
\expandafter\def\csname GW250331_013448_PYCBCMASSRATIO\endcsname{\reviewed{0.65}}
\expandafter\def\csname GW250619_203353_PYCBCMASSRATIO\endcsname{\reviewed{\text{--}}}
\expandafter\def\csname GW250628_182319_PYCBCMASSRATIO\endcsname{\reviewed{0.72}}
\expandafter\def\csname GW250629_055036_PYCBCMASSRATIO\endcsname{\reviewed{0.03}}
\expandafter\def\csname GW250629_121304_PYCBCMASSRATIO\endcsname{\reviewed{0.94}}
\expandafter\def\csname GW250701_203440_PYCBCMASSRATIO\endcsname{\reviewed{0.84}}
\expandafter\def\csname GW250701_231746_PYCBCMASSRATIO\endcsname{\reviewed{0.31}}
\expandafter\def\csname GW250702_133200_PYCBCMASSRATIO\endcsname{\reviewed{0.94}}
\expandafter\def\csname GW250704_043048_PYCBCMASSRATIO\endcsname{\reviewed{0.68}}
\expandafter\def\csname GW250704_132820_PYCBCMASSRATIO\endcsname{\reviewed{0.94}}
\expandafter\def\csname GW250705_162956_PYCBCMASSRATIO\endcsname{\reviewed{0.77}}
\expandafter\def\csname GW250711_032725_PYCBCMASSRATIO\endcsname{\reviewed{0.94}}
\expandafter\def\csname GW250711_064646_PYCBCMASSRATIO\endcsname{\reviewed{\text{--}}}
\expandafter\def\csname GW250712_142532_PYCBCMASSRATIO\endcsname{\reviewed{0.55}}
\expandafter\def\csname GW250717_090104_PYCBCMASSRATIO\endcsname{\reviewed{0.94}}
\expandafter\def\csname GW250725_040944_PYCBCMASSRATIO\endcsname{\reviewed{0.29}}
\expandafter\def\csname GW250725_042050_PYCBCMASSRATIO\endcsname{\reviewed{0.58}}
\expandafter\def\csname GW250726_082815_PYCBCMASSRATIO\endcsname{\reviewed{0.94}}
\expandafter\def\csname GW250727_180329_PYCBCMASSRATIO\endcsname{\reviewed{0.54}}
\expandafter\def\csname GW250727_200148_PYCBCMASSRATIO\endcsname{\reviewed{0.79}}
\expandafter\def\csname GW250727_220426_PYCBCMASSRATIO\endcsname{\reviewed{0.92}}
\expandafter\def\csname GW250802_202512_PYCBCMASSRATIO\endcsname{\reviewed{0.27}}
\expandafter\def\csname GW250802_223937_PYCBCMASSRATIO\endcsname{\reviewed{0.91}}
\expandafter\def\csname GW250804_005531_PYCBCMASSRATIO\endcsname{\reviewed{0.65}}
\expandafter\def\csname GW250805_134908_PYCBCMASSRATIO\endcsname{\reviewed{\text{--}}}
\expandafter\def\csname GW250806_074831_PYCBCMASSRATIO\endcsname{\reviewed{0.71}}
\expandafter\def\csname GW250810_024336_PYCBCMASSRATIO\endcsname{\reviewed{0.87}}
\expandafter\def\csname GW250810_091103_PYCBCMASSRATIO\endcsname{\reviewed{0.70}}
\expandafter\def\csname GW250810_142357_PYCBCMASSRATIO\endcsname{\reviewed{0.30}}
\expandafter\def\csname GW250813_021200_PYCBCMASSRATIO\endcsname{\reviewed{0.62}}
\expandafter\def\csname GW250815_155141_PYCBCMASSRATIO\endcsname{\reviewed{\text{--}}}
\expandafter\def\csname GW250816_090243_PYCBCMASSRATIO\endcsname{\reviewed{0.94}}
\expandafter\def\csname GW250818_020858_PYCBCMASSRATIO\endcsname{\reviewed{0.60}}
\expandafter\def\csname GW250827_012757_PYCBCMASSRATIO\endcsname{\reviewed{0.79}}
\expandafter\def\csname GW250827_224940_PYCBCMASSRATIO\endcsname{\reviewed{0.45}}
\expandafter\def\csname GW250830_032709_PYCBCMASSRATIO\endcsname{\reviewed{0.91}}
\expandafter\def\csname GW250830_102418_PYCBCMASSRATIO\endcsname{\reviewed{0.39}}
\expandafter\def\csname GW250901_185941_PYCBCMASSRATIO\endcsname{\reviewed{0.76}}
\expandafter\def\csname GW250903_191818_PYCBCMASSRATIO\endcsname{\reviewed{0.67}}
\expandafter\def\csname GW250904_033307_PYCBCMASSRATIO\endcsname{\reviewed{0.87}}
\expandafter\def\csname GW250904_102208_PYCBCMASSRATIO\endcsname{\reviewed{0.71}}
\expandafter\def\csname GW250904_134952_PYCBCMASSRATIO\endcsname{\reviewed{0.65}}
\expandafter\def\csname GW250906_122359_PYCBCMASSRATIO\endcsname{\reviewed{0.65}}
\expandafter\def\csname GW250908_143428_PYCBCMASSRATIO\endcsname{\reviewed{0.95}}
\expandafter\def\csname GW250911_074639_PYCBCMASSRATIO\endcsname{\reviewed{0.55}}
\expandafter\def\csname GW250912_064008_PYCBCMASSRATIO\endcsname{\reviewed{0.91}}
\expandafter\def\csname GW250912_200417_PYCBCMASSRATIO\endcsname{\reviewed{0.79}}
\expandafter\def\csname GW250917_132154_PYCBCMASSRATIO\endcsname{\reviewed{0.45}}
\expandafter\def\csname GW250926_021111_PYCBCMASSRATIO\endcsname{\reviewed{0.87}}
\expandafter\def\csname GW250927_152448_PYCBCMASSRATIO\endcsname{\reviewed{0.91}}
\expandafter\def\csname GW250927_173041_PYCBCMASSRATIO\endcsname{\reviewed{0.94}}
\expandafter\def\csname GW250929_002732_PYCBCMASSRATIO\endcsname{\reviewed{0.87}}
\expandafter\def\csname GW250929_024108_PYCBCMASSRATIO\endcsname{\reviewed{0.87}}
\expandafter\def\csname GW251006_233717_PYCBCMASSRATIO\endcsname{\reviewed{0.59}}
\expandafter\def\csname GW251007_073016_PYCBCMASSRATIO\endcsname{\reviewed{\text{--}}}
\expandafter\def\csname GW251013_024414_PYCBCMASSRATIO\endcsname{\reviewed{0.38}}
\expandafter\def\csname GW251014_113323_PYCBCMASSRATIO\endcsname{\reviewed{0.52}}
\expandafter\def\csname GW251016_125505_PYCBCMASSRATIO\endcsname{\reviewed{\text{--}}}
\expandafter\def\csname GW251018_152547_PYCBCMASSRATIO\endcsname{\reviewed{0.91}}
\expandafter\def\csname GW251021_032215_PYCBCMASSRATIO\endcsname{\reviewed{0.47}}
\expandafter\def\csname GW251026_211605_PYCBCMASSRATIO\endcsname{\reviewed{0.46}}
\expandafter\def\csname GW251031_185915_PYCBCMASSRATIO\endcsname{\reviewed{0.91}}
\expandafter\def\csname GW251103_220526_PYCBCMASSRATIO\endcsname{\reviewed{0.44}}
\expandafter\def\csname GW251105_125919_PYCBCMASSRATIO\endcsname{\reviewed{0.71}}
\expandafter\def\csname GW251108_103243_PYCBCMASSRATIO\endcsname{\reviewed{0.72}}
\expandafter\def\csname GW251108_173726_PYCBCMASSRATIO\endcsname{\reviewed{\text{--}}}
\expandafter\def\csname GW251108_191328_PYCBCMASSRATIO\endcsname{\reviewed{0.55}}
\expandafter\def\csname GW251110_054357_PYCBCMASSRATIO\endcsname{\reviewed{0.63}}
\expandafter\def\csname GW251116_232221_PYCBCMASSRATIO\endcsname{\reviewed{0.69}}
\expandafter\def\csname GW251117_213833_PYCBCMASSRATIO\endcsname{\reviewed{0.87}}

\expandafter\def\csname GW250129_035022_PYCBCCHIRPMASS\endcsname{\reviewed{\text{--}}}
\expandafter\def\csname GW250129_170803_PYCBCCHIRPMASS\endcsname{\reviewed{\text{--}}}
\expandafter\def\csname GW250131_031041_PYCBCCHIRPMASS\endcsname{\reviewed{24.77}}
\expandafter\def\csname GW250202_184902_PYCBCCHIRPMASS\endcsname{\reviewed{51.16}}
\expandafter\def\csname GW250204_052240_PYCBCCHIRPMASS\endcsname{\reviewed{78.74}}
\expandafter\def\csname GW250204_055259_PYCBCCHIRPMASS\endcsname{\reviewed{27.66}}
\expandafter\def\csname GW250205_103541_PYCBCCHIRPMASS\endcsname{\reviewed{10.13}}
\expandafter\def\csname GW250205_215215_PYCBCCHIRPMASS\endcsname{\reviewed{33.55}}
\expandafter\def\csname GW250206_212530_PYCBCCHIRPMASS\endcsname{\reviewed{\text{--}}}
\expandafter\def\csname GW250207_115645_PYCBCCHIRPMASS\endcsname{\reviewed{26.50}}
\expandafter\def\csname GW250207_160944_PYCBCCHIRPMASS\endcsname{\reviewed{62.61}}
\expandafter\def\csname GW250208_035106_PYCBCCHIRPMASS\endcsname{\reviewed{\text{--}}}
\expandafter\def\csname GW250208_112702_PYCBCCHIRPMASS\endcsname{\reviewed{\text{--}}}
\expandafter\def\csname GW250209_211438_PYCBCCHIRPMASS\endcsname{\reviewed{51.16}}
\expandafter\def\csname GW250210_123213_PYCBCCHIRPMASS\endcsname{\reviewed{\text{--}}}
\expandafter\def\csname GW250211_022546_PYCBCCHIRPMASS\endcsname{\reviewed{11.10}}
\expandafter\def\csname GW250211_043543_PYCBCCHIRPMASS\endcsname{\reviewed{38.70}}
\expandafter\def\csname GW250213_151127_PYCBCCHIRPMASS\endcsname{\reviewed{9.80}}
\expandafter\def\csname GW250226_224838_PYCBCCHIRPMASS\endcsname{\reviewed{45.67}}
\expandafter\def\csname GW250227_001245_PYCBCCHIRPMASS\endcsname{\reviewed{37.77}}
\expandafter\def\csname GW250228_013839_PYCBCCHIRPMASS\endcsname{\reviewed{38.70}}
\expandafter\def\csname GW250304_014131_PYCBCCHIRPMASS\endcsname{\reviewed{19.64}}
\expandafter\def\csname GW250304_062245_PYCBCCHIRPMASS\endcsname{\reviewed{18.34}}
\expandafter\def\csname GW250313_022623_PYCBCCHIRPMASS\endcsname{\reviewed{24.06}}
\expandafter\def\csname GW250315_015805_PYCBCCHIRPMASS\endcsname{\reviewed{\text{--}}}
\expandafter\def\csname GW250319_062536_PYCBCCHIRPMASS\endcsname{\reviewed{\text{--}}}
\expandafter\def\csname GW250319_125814_PYCBCCHIRPMASS\endcsname{\reviewed{33.55}}
\expandafter\def\csname GW250321_024326_PYCBCCHIRPMASS\endcsname{\reviewed{\text{--}}}
\expandafter\def\csname GW250326_015406_PYCBCCHIRPMASS\endcsname{\reviewed{51.16}}
\expandafter\def\csname GW250327_015331_PYCBCCHIRPMASS\endcsname{\reviewed{12.23}}
\expandafter\def\csname GW250328_054027_PYCBCCHIRPMASS\endcsname{\reviewed{8.93}}
\expandafter\def\csname GW250331_013448_PYCBCCHIRPMASS\endcsname{\reviewed{20.50}}
\expandafter\def\csname GW250619_203353_PYCBCCHIRPMASS\endcsname{\reviewed{\text{--}}}
\expandafter\def\csname GW250628_182319_PYCBCCHIRPMASS\endcsname{\reviewed{10.42}}
\expandafter\def\csname GW250629_055036_PYCBCCHIRPMASS\endcsname{\reviewed{16.50}}
\expandafter\def\csname GW250629_121304_PYCBCCHIRPMASS\endcsname{\reviewed{62.61}}
\expandafter\def\csname GW250701_203440_PYCBCCHIRPMASS\endcsname{\reviewed{27.89}}
\expandafter\def\csname GW250701_231746_PYCBCCHIRPMASS\endcsname{\reviewed{23.04}}
\expandafter\def\csname GW250702_133200_PYCBCCHIRPMASS\endcsname{\reviewed{62.61}}
\expandafter\def\csname GW250704_043048_PYCBCCHIRPMASS\endcsname{\reviewed{9.06}}
\expandafter\def\csname GW250704_132820_PYCBCCHIRPMASS\endcsname{\reviewed{62.61}}
\expandafter\def\csname GW250705_162956_PYCBCCHIRPMASS\endcsname{\reviewed{12.57}}
\expandafter\def\csname GW250711_032725_PYCBCCHIRPMASS\endcsname{\reviewed{62.61}}
\expandafter\def\csname GW250711_064646_PYCBCCHIRPMASS\endcsname{\reviewed{\text{--}}}
\expandafter\def\csname GW250712_142532_PYCBCCHIRPMASS\endcsname{\reviewed{44.13}}
\expandafter\def\csname GW250717_090104_PYCBCCHIRPMASS\endcsname{\reviewed{62.61}}
\expandafter\def\csname GW250725_040944_PYCBCCHIRPMASS\endcsname{\reviewed{14.95}}
\expandafter\def\csname GW250725_042050_PYCBCCHIRPMASS\endcsname{\reviewed{27.66}}
\expandafter\def\csname GW250726_082815_PYCBCCHIRPMASS\endcsname{\reviewed{62.61}}
\expandafter\def\csname GW250727_180329_PYCBCCHIRPMASS\endcsname{\reviewed{29.92}}
\expandafter\def\csname GW250727_200148_PYCBCCHIRPMASS\endcsname{\reviewed{38.70}}
\expandafter\def\csname GW250727_220426_PYCBCCHIRPMASS\endcsname{\reviewed{45.70}}
\expandafter\def\csname GW250802_202512_PYCBCCHIRPMASS\endcsname{\reviewed{39.66}}
\expandafter\def\csname GW250802_223937_PYCBCCHIRPMASS\endcsname{\reviewed{78.74}}
\expandafter\def\csname GW250804_005531_PYCBCCHIRPMASS\endcsname{\reviewed{3.17}}
\expandafter\def\csname GW250805_134908_PYCBCCHIRPMASS\endcsname{\reviewed{\text{--}}}
\expandafter\def\csname GW250806_074831_PYCBCCHIRPMASS\endcsname{\reviewed{45.67}}
\expandafter\def\csname GW250810_024336_PYCBCCHIRPMASS\endcsname{\reviewed{51.16}}
\expandafter\def\csname GW250810_091103_PYCBCCHIRPMASS\endcsname{\reviewed{31.79}}
\expandafter\def\csname GW250810_142357_PYCBCCHIRPMASS\endcsname{\reviewed{8.64}}
\expandafter\def\csname GW250813_021200_PYCBCCHIRPMASS\endcsname{\reviewed{28.16}}
\expandafter\def\csname GW250815_155141_PYCBCCHIRPMASS\endcsname{\reviewed{\text{--}}}
\expandafter\def\csname GW250816_090243_PYCBCCHIRPMASS\endcsname{\reviewed{62.61}}
\expandafter\def\csname GW250818_020858_PYCBCCHIRPMASS\endcsname{\reviewed{13.64}}
\expandafter\def\csname GW250827_012757_PYCBCCHIRPMASS\endcsname{\reviewed{38.70}}
\expandafter\def\csname GW250827_224940_PYCBCCHIRPMASS\endcsname{\reviewed{12.53}}
\expandafter\def\csname GW250830_032709_PYCBCCHIRPMASS\endcsname{\reviewed{78.74}}
\expandafter\def\csname GW250830_102418_PYCBCCHIRPMASS\endcsname{\reviewed{8.74}}
\expandafter\def\csname GW250901_185941_PYCBCCHIRPMASS\endcsname{\reviewed{21.82}}
\expandafter\def\csname GW250903_191818_PYCBCCHIRPMASS\endcsname{\reviewed{22.88}}
\expandafter\def\csname GW250904_033307_PYCBCCHIRPMASS\endcsname{\reviewed{32.04}}
\expandafter\def\csname GW250904_102208_PYCBCCHIRPMASS\endcsname{\reviewed{45.67}}
\expandafter\def\csname GW250904_134952_PYCBCCHIRPMASS\endcsname{\reviewed{26.29}}
\expandafter\def\csname GW250906_122359_PYCBCCHIRPMASS\endcsname{\reviewed{9.43}}
\expandafter\def\csname GW250908_143428_PYCBCCHIRPMASS\endcsname{\reviewed{12.52}}
\expandafter\def\csname GW250911_074639_PYCBCCHIRPMASS\endcsname{\reviewed{9.76}}
\expandafter\def\csname GW250912_064008_PYCBCCHIRPMASS\endcsname{\reviewed{78.74}}
\expandafter\def\csname GW250912_200417_PYCBCCHIRPMASS\endcsname{\reviewed{38.70}}
\expandafter\def\csname GW250917_132154_PYCBCCHIRPMASS\endcsname{\reviewed{9.41}}
\expandafter\def\csname GW250926_021111_PYCBCCHIRPMASS\endcsname{\reviewed{51.16}}
\expandafter\def\csname GW250927_152448_PYCBCCHIRPMASS\endcsname{\reviewed{78.74}}
\expandafter\def\csname GW250927_173041_PYCBCCHIRPMASS\endcsname{\reviewed{62.61}}
\expandafter\def\csname GW250929_002732_PYCBCCHIRPMASS\endcsname{\reviewed{51.16}}
\expandafter\def\csname GW250929_024108_PYCBCCHIRPMASS\endcsname{\reviewed{51.16}}
\expandafter\def\csname GW251006_233717_PYCBCCHIRPMASS\endcsname{\reviewed{10.07}}
\expandafter\def\csname GW251007_073016_PYCBCCHIRPMASS\endcsname{\reviewed{\text{--}}}
\expandafter\def\csname GW251013_024414_PYCBCCHIRPMASS\endcsname{\reviewed{63.02}}
\expandafter\def\csname GW251014_113323_PYCBCCHIRPMASS\endcsname{\reviewed{12.86}}
\expandafter\def\csname GW251016_125505_PYCBCCHIRPMASS\endcsname{\reviewed{\text{--}}}
\expandafter\def\csname GW251018_152547_PYCBCCHIRPMASS\endcsname{\reviewed{78.74}}
\expandafter\def\csname GW251021_032215_PYCBCCHIRPMASS\endcsname{\reviewed{82.74}}
\expandafter\def\csname GW251026_211605_PYCBCCHIRPMASS\endcsname{\reviewed{10.48}}
\expandafter\def\csname GW251031_185915_PYCBCCHIRPMASS\endcsname{\reviewed{78.74}}
\expandafter\def\csname GW251103_220526_PYCBCCHIRPMASS\endcsname{\reviewed{24.40}}
\expandafter\def\csname GW251105_125919_PYCBCCHIRPMASS\endcsname{\reviewed{45.67}}
\expandafter\def\csname GW251108_103243_PYCBCCHIRPMASS\endcsname{\reviewed{10.42}}
\expandafter\def\csname GW251108_173726_PYCBCCHIRPMASS\endcsname{\reviewed{\text{--}}}
\expandafter\def\csname GW251108_191328_PYCBCCHIRPMASS\endcsname{\reviewed{37.77}}
\expandafter\def\csname GW251110_054357_PYCBCCHIRPMASS\endcsname{\reviewed{32.21}}
\expandafter\def\csname GW251116_232221_PYCBCCHIRPMASS\endcsname{\reviewed{33.55}}
\expandafter\def\csname GW251117_213833_PYCBCCHIRPMASS\endcsname{\reviewed{51.16}}

\expandafter\def\csname GW250129_035022_MINFAR\endcsname{\reviewed{\ensuremath{\ensuremath{6.4}~\mathrm{yr}^{-1}}}}
\expandafter\def\csname GW250129_170803_MINFAR\endcsname{\reviewed{\ensuremath{\ensuremath{11}~\mathrm{yr}^{-1}}}}
\expandafter\def\csname GW250131_031041_MINFAR\endcsname{\reviewed{\ensuremath{\ensuremath{8.7}~\mathrm{yr}^{-1}}}}
\expandafter\def\csname GW250202_184902_MINFAR\endcsname{\reviewed{\ensuremath{\ensuremath{0.39}~\mathrm{yr}^{-1}}}}
\expandafter\def\csname GW250204_052240_MINFAR\endcsname{\reviewed{\ensuremath{\ensuremath{1.4}~\mathrm{yr}^{-1}}}}
\expandafter\def\csname GW250204_055259_MINFAR\endcsname{\reviewed{\ensuremath{\ensuremath{1.0 \times 10^{-5}}~\mathrm{yr}^{-1}}}}
\expandafter\def\csname GW250205_103541_MINFAR\endcsname{\reviewed{\ensuremath{\ensuremath{1.0 \times 10^{-5}}~\mathrm{yr}^{-1}}}}
\expandafter\def\csname GW250205_215215_MINFAR\endcsname{\reviewed{\ensuremath{\ensuremath{0.0083}~\mathrm{yr}^{-1}}}}
\expandafter\def\csname GW250206_212530_MINFAR\endcsname{\reviewed{\ensuremath{\ensuremath{2.7}~\mathrm{yr}^{-1}}}}
\expandafter\def\csname GW250207_115645_MINFAR\endcsname{\reviewed{\ensuremath{\ensuremath{1.0 \times 10^{-5}}~\mathrm{yr}^{-1}}}}
\expandafter\def\csname GW250207_160944_MINFAR\endcsname{\reviewed{\ensuremath{\ensuremath{4.9}~\mathrm{yr}^{-1}}}}
\expandafter\def\csname GW250208_035106_MINFAR\endcsname{\reviewed{\ensuremath{\ensuremath{3.6 \times 10^{-4}}~\mathrm{yr}^{-1}}}}
\expandafter\def\csname GW250208_112702_MINFAR\endcsname{\reviewed{\ensuremath{\ensuremath{0.64}~\mathrm{yr}^{-1}}}}
\expandafter\def\csname GW250209_211438_MINFAR\endcsname{\reviewed{\ensuremath{\ensuremath{8.4}~\mathrm{yr}^{-1}}}}
\expandafter\def\csname GW250210_123213_MINFAR\endcsname{\reviewed{\ensuremath{\ensuremath{0.94}~\mathrm{yr}^{-1}}}}
\expandafter\def\csname GW250211_022546_MINFAR\endcsname{\reviewed{\ensuremath{\ensuremath{1.0 \times 10^{-5}}~\mathrm{yr}^{-1}}}}
\expandafter\def\csname GW250211_043543_MINFAR\endcsname{\reviewed{\ensuremath{\ensuremath{0.041}~\mathrm{yr}^{-1}}}}
\expandafter\def\csname GW250213_151127_MINFAR\endcsname{\reviewed{\ensuremath{\ensuremath{1.5 \times 10^{-4}}~\mathrm{yr}^{-1}}}}
\expandafter\def\csname GW250226_224838_MINFAR\endcsname{\reviewed{\ensuremath{\ensuremath{1.0 \times 10^{-5}}~\mathrm{yr}^{-1}}}}
\expandafter\def\csname GW250227_001245_MINFAR\endcsname{\reviewed{\ensuremath{\ensuremath{4.1 \times 10^{-5}}~\mathrm{yr}^{-1}}}}
\expandafter\def\csname GW250228_013839_MINFAR\endcsname{\reviewed{\ensuremath{\ensuremath{10}~\mathrm{yr}^{-1}}}}
\expandafter\def\csname GW250304_014131_MINFAR\endcsname{\reviewed{\ensuremath{\ensuremath{0.40}~\mathrm{yr}^{-1}}}}
\expandafter\def\csname GW250304_062245_MINFAR\endcsname{\reviewed{\ensuremath{\ensuremath{0.77}~\mathrm{yr}^{-1}}}}
\expandafter\def\csname GW250313_022623_MINFAR\endcsname{\reviewed{\ensuremath{\ensuremath{6.6}~\mathrm{yr}^{-1}}}}
\expandafter\def\csname GW250315_015805_MINFAR\endcsname{\reviewed{\ensuremath{\ensuremath{10}~\mathrm{yr}^{-1}}}}
\expandafter\def\csname GW250319_062536_MINFAR\endcsname{\reviewed{\ensuremath{\ensuremath{0.0045}~\mathrm{yr}^{-1}}}}
\expandafter\def\csname GW250319_125814_MINFAR\endcsname{\reviewed{\ensuremath{\ensuremath{9.2}~\mathrm{yr}^{-1}}}}
\expandafter\def\csname GW250321_024326_MINFAR\endcsname{\reviewed{\ensuremath{\ensuremath{4.8}~\mathrm{yr}^{-1}}}}
\expandafter\def\csname GW250326_015406_MINFAR\endcsname{\reviewed{\ensuremath{\ensuremath{1.4 \times 10^{-5}}~\mathrm{yr}^{-1}}}}
\expandafter\def\csname GW250327_015331_MINFAR\endcsname{\reviewed{\ensuremath{\ensuremath{0.33}~\mathrm{yr}^{-1}}}}
\expandafter\def\csname GW250328_054027_MINFAR\endcsname{\reviewed{\ensuremath{\ensuremath{1.0 \times 10^{-5}}~\mathrm{yr}^{-1}}}}
\expandafter\def\csname GW250331_013448_MINFAR\endcsname{\reviewed{\ensuremath{\ensuremath{1.0 \times 10^{-5}}~\mathrm{yr}^{-1}}}}
\expandafter\def\csname GW250619_203353_MINFAR\endcsname{\reviewed{\ensuremath{\ensuremath{7.1}~\mathrm{yr}^{-1}}}}
\expandafter\def\csname GW250628_182319_MINFAR\endcsname{\reviewed{\ensuremath{\ensuremath{1.0 \times 10^{-5}}~\mathrm{yr}^{-1}}}}
\expandafter\def\csname GW250629_055036_MINFAR\endcsname{\reviewed{\ensuremath{\ensuremath{0.0022}~\mathrm{yr}^{-1}}}}
\expandafter\def\csname GW250629_121304_MINFAR\endcsname{\reviewed{\ensuremath{\ensuremath{0.0079}~\mathrm{yr}^{-1}}}}
\expandafter\def\csname GW250701_203440_MINFAR\endcsname{\reviewed{\ensuremath{\ensuremath{1.0 \times 10^{-5}}~\mathrm{yr}^{-1}}}}
\expandafter\def\csname GW250701_231746_MINFAR\endcsname{\reviewed{\ensuremath{\ensuremath{1.0 \times 10^{-5}}~\mathrm{yr}^{-1}}}}
\expandafter\def\csname GW250702_133200_MINFAR\endcsname{\reviewed{\ensuremath{\ensuremath{0.20}~\mathrm{yr}^{-1}}}}
\expandafter\def\csname GW250704_043048_MINFAR\endcsname{\reviewed{\ensuremath{\ensuremath{1.0 \times 10^{-5}}~\mathrm{yr}^{-1}}}}
\expandafter\def\csname GW250704_132820_MINFAR\endcsname{\reviewed{\ensuremath{\ensuremath{3.3}~\mathrm{yr}^{-1}}}}
\expandafter\def\csname GW250705_162956_MINFAR\endcsname{\reviewed{\ensuremath{\ensuremath{1.1 \times 10^{-4}}~\mathrm{yr}^{-1}}}}
\expandafter\def\csname GW250711_032725_MINFAR\endcsname{\reviewed{\ensuremath{\ensuremath{0.023}~\mathrm{yr}^{-1}}}}
\expandafter\def\csname GW250711_064646_MINFAR\endcsname{\reviewed{\ensuremath{\ensuremath{8.1}~\mathrm{yr}^{-1}}}}
\expandafter\def\csname GW250712_142532_MINFAR\endcsname{\reviewed{\ensuremath{\ensuremath{3.0 \times 10^{-5}}~\mathrm{yr}^{-1}}}}
\expandafter\def\csname GW250717_090104_MINFAR\endcsname{\reviewed{\ensuremath{\ensuremath{0.44}~\mathrm{yr}^{-1}}}}
\expandafter\def\csname GW250725_040944_MINFAR\endcsname{\reviewed{\ensuremath{\ensuremath{1.0 \times 10^{-5}}~\mathrm{yr}^{-1}}}}
\expandafter\def\csname GW250725_042050_MINFAR\endcsname{\reviewed{\ensuremath{\ensuremath{8.0 \times 10^{-4}}~\mathrm{yr}^{-1}}}}
\expandafter\def\csname GW250726_082815_MINFAR\endcsname{\reviewed{\ensuremath{\ensuremath{1.0 \times 10^{-5}}~\mathrm{yr}^{-1}}}}
\expandafter\def\csname GW250727_180329_MINFAR\endcsname{\reviewed{\ensuremath{\ensuremath{1.0 \times 10^{-5}}~\mathrm{yr}^{-1}}}}
\expandafter\def\csname GW250727_200148_MINFAR\endcsname{\reviewed{\ensuremath{\ensuremath{1.0 \times 10^{-5}}~\mathrm{yr}^{-1}}}}
\expandafter\def\csname GW250727_220426_MINFAR\endcsname{\reviewed{\ensuremath{\ensuremath{4.4}~\mathrm{yr}^{-1}}}}
\expandafter\def\csname GW250802_202512_MINFAR\endcsname{\reviewed{\ensuremath{\ensuremath{3.5}~\mathrm{yr}^{-1}}}}
\expandafter\def\csname GW250802_223937_MINFAR\endcsname{\reviewed{\ensuremath{\ensuremath{6.1}~\mathrm{yr}^{-1}}}}
\expandafter\def\csname GW250804_005531_MINFAR\endcsname{\reviewed{\ensuremath{\ensuremath{11}~\mathrm{yr}^{-1}}}}
\expandafter\def\csname GW250805_134908_MINFAR\endcsname{\reviewed{\ensuremath{\ensuremath{1.6}~\mathrm{yr}^{-1}}}}
\expandafter\def\csname GW250806_074831_MINFAR\endcsname{\reviewed{\ensuremath{\ensuremath{8.2}~\mathrm{yr}^{-1}}}}
\expandafter\def\csname GW250810_024336_MINFAR\endcsname{\reviewed{\ensuremath{\ensuremath{8.5}~\mathrm{yr}^{-1}}}}
\expandafter\def\csname GW250810_091103_MINFAR\endcsname{\reviewed{\ensuremath{\ensuremath{2.5}~\mathrm{yr}^{-1}}}}
\expandafter\def\csname GW250810_142357_MINFAR\endcsname{\reviewed{\ensuremath{\ensuremath{1.0 \times 10^{-5}}~\mathrm{yr}^{-1}}}}
\expandafter\def\csname GW250813_021200_MINFAR\endcsname{\reviewed{\ensuremath{\ensuremath{1.0 \times 10^{-5}}~\mathrm{yr}^{-1}}}}
\expandafter\def\csname GW250815_155141_MINFAR\endcsname{\reviewed{\ensuremath{\ensuremath{7.3}~\mathrm{yr}^{-1}}}}
\expandafter\def\csname GW250816_090243_MINFAR\endcsname{\reviewed{\ensuremath{\ensuremath{5.2}~\mathrm{yr}^{-1}}}}
\expandafter\def\csname GW250818_020858_MINFAR\endcsname{\reviewed{\ensuremath{\ensuremath{1.0 \times 10^{-5}}~\mathrm{yr}^{-1}}}}
\expandafter\def\csname GW250827_012757_MINFAR\endcsname{\reviewed{\ensuremath{\ensuremath{1.0 \times 10^{-5}}~\mathrm{yr}^{-1}}}}
\expandafter\def\csname GW250827_224940_MINFAR\endcsname{\reviewed{\ensuremath{\ensuremath{1.0 \times 10^{-5}}~\mathrm{yr}^{-1}}}}
\expandafter\def\csname GW250830_032709_MINFAR\endcsname{\reviewed{\ensuremath{\ensuremath{1.0 \times 10^{-5}}~\mathrm{yr}^{-1}}}}
\expandafter\def\csname GW250830_102418_MINFAR\endcsname{\reviewed{\ensuremath{\ensuremath{1.0 \times 10^{-5}}~\mathrm{yr}^{-1}}}}
\expandafter\def\csname GW250901_185941_MINFAR\endcsname{\reviewed{\ensuremath{\ensuremath{1.0 \times 10^{-5}}~\mathrm{yr}^{-1}}}}
\expandafter\def\csname GW250903_191818_MINFAR\endcsname{\reviewed{\ensuremath{\ensuremath{2.5}~\mathrm{yr}^{-1}}}}
\expandafter\def\csname GW250904_033307_MINFAR\endcsname{\reviewed{\ensuremath{\ensuremath{1.0 \times 10^{-5}}~\mathrm{yr}^{-1}}}}
\expandafter\def\csname GW250904_102208_MINFAR\endcsname{\reviewed{\ensuremath{\ensuremath{1.0 \times 10^{-5}}~\mathrm{yr}^{-1}}}}
\expandafter\def\csname GW250904_134952_MINFAR\endcsname{\reviewed{\ensuremath{\ensuremath{1.0 \times 10^{-5}}~\mathrm{yr}^{-1}}}}
\expandafter\def\csname GW250906_122359_MINFAR\endcsname{\reviewed{\ensuremath{\ensuremath{1.0 \times 10^{-5}}~\mathrm{yr}^{-1}}}}
\expandafter\def\csname GW250908_143428_MINFAR\endcsname{\reviewed{\ensuremath{\ensuremath{0.023}~\mathrm{yr}^{-1}}}}
\expandafter\def\csname GW250911_074639_MINFAR\endcsname{\reviewed{\ensuremath{\ensuremath{1.0 \times 10^{-5}}~\mathrm{yr}^{-1}}}}
\expandafter\def\csname GW250912_064008_MINFAR\endcsname{\reviewed{\ensuremath{\ensuremath{1.0 \times 10^{-5}}~\mathrm{yr}^{-1}}}}
\expandafter\def\csname GW250912_200417_MINFAR\endcsname{\reviewed{\ensuremath{\ensuremath{4.7}~\mathrm{yr}^{-1}}}}
\expandafter\def\csname GW250917_132154_MINFAR\endcsname{\reviewed{\ensuremath{\ensuremath{1.0 \times 10^{-5}}~\mathrm{yr}^{-1}}}}
\expandafter\def\csname GW250926_021111_MINFAR\endcsname{\reviewed{\ensuremath{\ensuremath{2.9}~\mathrm{yr}^{-1}}}}
\expandafter\def\csname GW250927_152448_MINFAR\endcsname{\reviewed{\ensuremath{\ensuremath{0.22}~\mathrm{yr}^{-1}}}}
\expandafter\def\csname GW250927_173041_MINFAR\endcsname{\reviewed{\ensuremath{\ensuremath{0.23}~\mathrm{yr}^{-1}}}}
\expandafter\def\csname GW250929_002732_MINFAR\endcsname{\reviewed{\ensuremath{\ensuremath{0.014}~\mathrm{yr}^{-1}}}}
\expandafter\def\csname GW250929_024108_MINFAR\endcsname{\reviewed{\ensuremath{\ensuremath{4.7}~\mathrm{yr}^{-1}}}}
\expandafter\def\csname GW251006_233717_MINFAR\endcsname{\reviewed{\ensuremath{\ensuremath{1.0 \times 10^{-5}}~\mathrm{yr}^{-1}}}}
\expandafter\def\csname GW251007_073016_MINFAR\endcsname{\reviewed{\ensuremath{\ensuremath{2.0}~\mathrm{yr}^{-1}}}}
\expandafter\def\csname GW251013_024414_MINFAR\endcsname{\reviewed{\ensuremath{\ensuremath{10.0 \times 10^{-4}}~\mathrm{yr}^{-1}}}}
\expandafter\def\csname GW251014_113323_MINFAR\endcsname{\reviewed{\ensuremath{\ensuremath{1.0 \times 10^{-5}}~\mathrm{yr}^{-1}}}}
\expandafter\def\csname GW251016_125505_MINFAR\endcsname{\reviewed{\ensuremath{\ensuremath{4.3}~\mathrm{yr}^{-1}}}}
\expandafter\def\csname GW251018_152547_MINFAR\endcsname{\reviewed{\ensuremath{\ensuremath{1.0 \times 10^{-5}}~\mathrm{yr}^{-1}}}}
\expandafter\def\csname GW251021_032215_MINFAR\endcsname{\reviewed{\ensuremath{\ensuremath{1.2 \times 10^{-5}}~\mathrm{yr}^{-1}}}}
\expandafter\def\csname GW251026_211605_MINFAR\endcsname{\reviewed{\ensuremath{\ensuremath{1.0 \times 10^{-5}}~\mathrm{yr}^{-1}}}}
\expandafter\def\csname GW251031_185915_MINFAR\endcsname{\reviewed{\ensuremath{\ensuremath{2.5 \times 10^{-4}}~\mathrm{yr}^{-1}}}}
\expandafter\def\csname GW251103_220526_MINFAR\endcsname{\reviewed{\ensuremath{\ensuremath{1.0 \times 10^{-5}}~\mathrm{yr}^{-1}}}}
\expandafter\def\csname GW251105_125919_MINFAR\endcsname{\reviewed{\ensuremath{\ensuremath{1.0 \times 10^{-5}}~\mathrm{yr}^{-1}}}}
\expandafter\def\csname GW251108_103243_MINFAR\endcsname{\reviewed{\ensuremath{\ensuremath{1.0 \times 10^{-5}}~\mathrm{yr}^{-1}}}}
\expandafter\def\csname GW251108_173726_MINFAR\endcsname{\reviewed{\ensuremath{\ensuremath{5.4}~\mathrm{yr}^{-1}}}}
\expandafter\def\csname GW251108_191328_MINFAR\endcsname{\reviewed{\ensuremath{\ensuremath{1.7 \times 10^{-5}}~\mathrm{yr}^{-1}}}}
\expandafter\def\csname GW251110_054357_MINFAR\endcsname{\reviewed{\ensuremath{\ensuremath{2.0}~\mathrm{yr}^{-1}}}}
\expandafter\def\csname GW251116_232221_MINFAR\endcsname{\reviewed{\ensuremath{\ensuremath{1.0 \times 10^{-5}}~\mathrm{yr}^{-1}}}}
\expandafter\def\csname GW251117_213833_MINFAR\endcsname{\reviewed{\ensuremath{\ensuremath{1.0 \times 10^{-5}}~\mathrm{yr}^{-1}}}}

\expandafter\def\csname GW250129_035022_CWBFAR\endcsname{\reviewed{\ensuremath{6.4}}}
\expandafter\def\csname GW250129_170803_CWBFAR\endcsname{\reviewed{\text{--}}}
\expandafter\def\csname GW250131_031041_CWBFAR\endcsname{\reviewed{\text{--}}}
\expandafter\def\csname GW250202_184902_CWBFAR\endcsname{\reviewed{\text{--}}}
\expandafter\def\csname GW250204_052240_CWBFAR\endcsname{\reviewed{\text{--}}}
\expandafter\def\csname GW250204_055259_CWBFAR\endcsname{\reviewed{\ensuremath{0.0012}}}
\expandafter\def\csname GW250205_103541_CWBFAR\endcsname{\reviewed{\ensuremath{220}}}
\expandafter\def\csname GW250205_215215_CWBFAR\endcsname{\reviewed{\ensuremath{11}}}
\expandafter\def\csname GW250206_212530_CWBFAR\endcsname{\reviewed{\text{--}}}
\expandafter\def\csname GW250207_115645_CWBFAR\endcsname{\reviewed{\text{--}}}
\expandafter\def\csname GW250207_160944_CWBFAR\endcsname{\reviewed{\ensuremath{4.9}}}
\expandafter\def\csname GW250208_035106_CWBFAR\endcsname{\reviewed{\text{--}}}
\expandafter\def\csname GW250208_112702_CWBFAR\endcsname{\reviewed{\ensuremath{0.64}}}
\expandafter\def\csname GW250209_211438_CWBFAR\endcsname{\reviewed{\text{--}}}
\expandafter\def\csname GW250210_123213_CWBFAR\endcsname{\reviewed{\text{--}}}
\expandafter\def\csname GW250211_022546_CWBFAR\endcsname{\reviewed{\ensuremath{5.7}}}
\expandafter\def\csname GW250211_043543_CWBFAR\endcsname{\reviewed{\ensuremath{1.9}}}
\expandafter\def\csname GW250213_151127_CWBFAR\endcsname{\reviewed{\text{--}}}
\expandafter\def\csname GW250226_224838_CWBFAR\endcsname{\reviewed{\ensuremath{0.015}}}
\expandafter\def\csname GW250227_001245_CWBFAR\endcsname{\reviewed{\text{--}}}
\expandafter\def\csname GW250228_013839_CWBFAR\endcsname{\reviewed{\text{--}}}
\expandafter\def\csname GW250304_014131_CWBFAR\endcsname{\reviewed{\text{--}}}
\expandafter\def\csname GW250304_062245_CWBFAR\endcsname{\reviewed{\text{--}}}
\expandafter\def\csname GW250313_022623_CWBFAR\endcsname{\reviewed{\text{--}}}
\expandafter\def\csname GW250315_015805_CWBFAR\endcsname{\reviewed{\text{--}}}
\expandafter\def\csname GW250319_062536_CWBFAR\endcsname{\reviewed{\text{--}}}
\expandafter\def\csname GW250319_125814_CWBFAR\endcsname{\reviewed{\text{--}}}
\expandafter\def\csname GW250321_024326_CWBFAR\endcsname{\reviewed{\ensuremath{69}}}
\expandafter\def\csname GW250326_015406_CWBFAR\endcsname{\reviewed{\ensuremath{0.0054}}}
\expandafter\def\csname GW250327_015331_CWBFAR\endcsname{\reviewed{\text{--}}}
\expandafter\def\csname GW250328_054027_CWBFAR\endcsname{\reviewed{\ensuremath{8.9 \times 10^{-4}}}}
\expandafter\def\csname GW250331_013448_CWBFAR\endcsname{\reviewed{\ensuremath{8.9 \times 10^{-4}}}}
\expandafter\def\csname GW250619_203353_CWBFAR\endcsname{\reviewed{\text{--}}}
\expandafter\def\csname GW250628_182319_CWBFAR\endcsname{\reviewed{\ensuremath{85}}}
\expandafter\def\csname GW250629_055036_CWBFAR\endcsname{\reviewed{\ensuremath{0.0022}}}
\expandafter\def\csname GW250629_121304_CWBFAR\endcsname{\reviewed{\ensuremath{0.0079}}}
\expandafter\def\csname GW250701_203440_CWBFAR\endcsname{\reviewed{\text{--}}}
\expandafter\def\csname GW250701_231746_CWBFAR\endcsname{\reviewed{\text{--}}}
\expandafter\def\csname GW250702_133200_CWBFAR\endcsname{\reviewed{\ensuremath{17}}}
\expandafter\def\csname GW250704_043048_CWBFAR\endcsname{\reviewed{\ensuremath{1.1}}}
\expandafter\def\csname GW250704_132820_CWBFAR\endcsname{\reviewed{\ensuremath{7.6}}}
\expandafter\def\csname GW250705_162956_CWBFAR\endcsname{\reviewed{\text{--}}}
\expandafter\def\csname GW250711_032725_CWBFAR\endcsname{\reviewed{\ensuremath{7.1}}}
\expandafter\def\csname GW250711_064646_CWBFAR\endcsname{\reviewed{\ensuremath{8.1}}}
\expandafter\def\csname GW250712_142532_CWBFAR\endcsname{\reviewed{\ensuremath{0.011}}}
\expandafter\def\csname GW250717_090104_CWBFAR\endcsname{\reviewed{\ensuremath{12}}}
\expandafter\def\csname GW250725_040944_CWBFAR\endcsname{\reviewed{\text{--}}}
\expandafter\def\csname GW250725_042050_CWBFAR\endcsname{\reviewed{\ensuremath{0.92}}}
\expandafter\def\csname GW250726_082815_CWBFAR\endcsname{\reviewed{\ensuremath{0.0012}}}
\expandafter\def\csname GW250727_180329_CWBFAR\endcsname{\reviewed{\ensuremath{0.0012}}}
\expandafter\def\csname GW250727_200148_CWBFAR\endcsname{\reviewed{\ensuremath{0.0083}}}
\expandafter\def\csname GW250727_220426_CWBFAR\endcsname{\reviewed{\ensuremath{670}}}
\expandafter\def\csname GW250802_202512_CWBFAR\endcsname{\reviewed{\ensuremath{270}}}
\expandafter\def\csname GW250802_223937_CWBFAR\endcsname{\reviewed{\text{--}}}
\expandafter\def\csname GW250804_005531_CWBFAR\endcsname{\reviewed{\text{--}}}
\expandafter\def\csname GW250805_134908_CWBFAR\endcsname{\reviewed{\text{--}}}
\expandafter\def\csname GW250806_074831_CWBFAR\endcsname{\reviewed{\text{--}}}
\expandafter\def\csname GW250810_024336_CWBFAR\endcsname{\reviewed{\text{--}}}
\expandafter\def\csname GW250810_091103_CWBFAR\endcsname{\reviewed{\text{--}}}
\expandafter\def\csname GW250810_142357_CWBFAR\endcsname{\reviewed{\text{--}}}
\expandafter\def\csname GW250813_021200_CWBFAR\endcsname{\reviewed{\ensuremath{9.7 \times 10^{-4}}}}
\expandafter\def\csname GW250815_155141_CWBFAR\endcsname{\reviewed{\ensuremath{7.3}}}
\expandafter\def\csname GW250816_090243_CWBFAR\endcsname{\reviewed{\text{--}}}
\expandafter\def\csname GW250818_020858_CWBFAR\endcsname{\reviewed{\text{--}}}
\expandafter\def\csname GW250827_012757_CWBFAR\endcsname{\reviewed{\ensuremath{9.7 \times 10^{-4}}}}
\expandafter\def\csname GW250827_224940_CWBFAR\endcsname{\reviewed{\text{--}}}
\expandafter\def\csname GW250830_032709_CWBFAR\endcsname{\reviewed{\ensuremath{9.7 \times 10^{-4}}}}
\expandafter\def\csname GW250830_102418_CWBFAR\endcsname{\reviewed{\ensuremath{9.7 \times 10^{-4}}}}
\expandafter\def\csname GW250901_185941_CWBFAR\endcsname{\reviewed{\ensuremath{39}}}
\expandafter\def\csname GW250903_191818_CWBFAR\endcsname{\reviewed{\text{--}}}
\expandafter\def\csname GW250904_033307_CWBFAR\endcsname{\reviewed{\ensuremath{9.7 \times 10^{-4}}}}
\expandafter\def\csname GW250904_102208_CWBFAR\endcsname{\reviewed{\ensuremath{9.7 \times 10^{-4}}}}
\expandafter\def\csname GW250904_134952_CWBFAR\endcsname{\reviewed{\ensuremath{9.7 \times 10^{-4}}}}
\expandafter\def\csname GW250906_122359_CWBFAR\endcsname{\reviewed{\ensuremath{12}}}
\expandafter\def\csname GW250908_143428_CWBFAR\endcsname{\reviewed{\text{--}}}
\expandafter\def\csname GW250911_074639_CWBFAR\endcsname{\reviewed{\text{--}}}
\expandafter\def\csname GW250912_064008_CWBFAR\endcsname{\reviewed{\text{--}}}
\expandafter\def\csname GW250912_200417_CWBFAR\endcsname{\reviewed{\text{--}}}
\expandafter\def\csname GW250917_132154_CWBFAR\endcsname{\reviewed{\text{--}}}
\expandafter\def\csname GW250926_021111_CWBFAR\endcsname{\reviewed{\text{--}}}
\expandafter\def\csname GW250927_152448_CWBFAR\endcsname{\reviewed{\ensuremath{160}}}
\expandafter\def\csname GW250927_173041_CWBFAR\endcsname{\reviewed{\text{--}}}
\expandafter\def\csname GW250929_002732_CWBFAR\endcsname{\reviewed{\ensuremath{0.014}}}
\expandafter\def\csname GW250929_024108_CWBFAR\endcsname{\reviewed{\ensuremath{4.7}}}
\expandafter\def\csname GW251006_233717_CWBFAR\endcsname{\reviewed{\ensuremath{140}}}
\expandafter\def\csname GW251007_073016_CWBFAR\endcsname{\reviewed{\text{--}}}
\expandafter\def\csname GW251013_024414_CWBFAR\endcsname{\reviewed{\ensuremath{10.0 \times 10^{-4}}}}
\expandafter\def\csname GW251014_113323_CWBFAR\endcsname{\reviewed{\ensuremath{10.0 \times 10^{-4}}}}
\expandafter\def\csname GW251016_125505_CWBFAR\endcsname{\reviewed{\text{--}}}
\expandafter\def\csname GW251018_152547_CWBFAR\endcsname{\reviewed{\ensuremath{10.0 \times 10^{-4}}}}
\expandafter\def\csname GW251021_032215_CWBFAR\endcsname{\reviewed{\ensuremath{10.0 \times 10^{-4}}}}
\expandafter\def\csname GW251026_211605_CWBFAR\endcsname{\reviewed{\ensuremath{0.0020}}}
\expandafter\def\csname GW251031_185915_CWBFAR\endcsname{\reviewed{\ensuremath{0.0012}}}
\expandafter\def\csname GW251103_220526_CWBFAR\endcsname{\reviewed{\ensuremath{0.0024}}}
\expandafter\def\csname GW251105_125919_CWBFAR\endcsname{\reviewed{\ensuremath{0.0012}}}
\expandafter\def\csname GW251108_103243_CWBFAR\endcsname{\reviewed{\text{--}}}
\expandafter\def\csname GW251108_173726_CWBFAR\endcsname{\reviewed{\ensuremath{5.4}}}
\expandafter\def\csname GW251108_191328_CWBFAR\endcsname{\reviewed{\ensuremath{0.0012}}}
\expandafter\def\csname GW251110_054357_CWBFAR\endcsname{\reviewed{\ensuremath{5.3}}}
\expandafter\def\csname GW251116_232221_CWBFAR\endcsname{\reviewed{\ensuremath{0.0012}}}
\expandafter\def\csname GW251117_213833_CWBFAR\endcsname{\reviewed{\ensuremath{0.0012}}}
\newcommand{\CWBFAR}[1]{\csname #1_CWBFAR\endcsname}

\expandafter\def\csname GW250129_035022_CWBIFAR\endcsname{\reviewed{\ensuremath{0.16}}}
\expandafter\def\csname GW250129_170803_CWBIFAR\endcsname{\reviewed{\text{--}}}
\expandafter\def\csname GW250131_031041_CWBIFAR\endcsname{\reviewed{\text{--}}}
\expandafter\def\csname GW250202_184902_CWBIFAR\endcsname{\reviewed{\text{--}}}
\expandafter\def\csname GW250204_052240_CWBIFAR\endcsname{\reviewed{\text{--}}}
\expandafter\def\csname GW250204_055259_CWBIFAR\endcsname{\reviewed{\ensuremath{820}}}
\expandafter\def\csname GW250205_103541_CWBIFAR\endcsname{\reviewed{\ensuremath{0.0045}}}
\expandafter\def\csname GW250205_215215_CWBIFAR\endcsname{\reviewed{\ensuremath{0.088}}}
\expandafter\def\csname GW250206_212530_CWBIFAR\endcsname{\reviewed{\text{--}}}
\expandafter\def\csname GW250207_115645_CWBIFAR\endcsname{\reviewed{\text{--}}}
\expandafter\def\csname GW250207_160944_CWBIFAR\endcsname{\reviewed{\ensuremath{0.20}}}
\expandafter\def\csname GW250208_035106_CWBIFAR\endcsname{\reviewed{\text{--}}}
\expandafter\def\csname GW250208_112702_CWBIFAR\endcsname{\reviewed{\ensuremath{1.6}}}
\expandafter\def\csname GW250209_211438_CWBIFAR\endcsname{\reviewed{\text{--}}}
\expandafter\def\csname GW250210_123213_CWBIFAR\endcsname{\reviewed{\text{--}}}
\expandafter\def\csname GW250211_022546_CWBIFAR\endcsname{\reviewed{\ensuremath{0.17}}}
\expandafter\def\csname GW250211_043543_CWBIFAR\endcsname{\reviewed{\ensuremath{0.54}}}
\expandafter\def\csname GW250213_151127_CWBIFAR\endcsname{\reviewed{\text{--}}}
\expandafter\def\csname GW250226_224838_CWBIFAR\endcsname{\reviewed{\ensuremath{66}}}
\expandafter\def\csname GW250227_001245_CWBIFAR\endcsname{\reviewed{\text{--}}}
\expandafter\def\csname GW250228_013839_CWBIFAR\endcsname{\reviewed{\text{--}}}
\expandafter\def\csname GW250304_014131_CWBIFAR\endcsname{\reviewed{\text{--}}}
\expandafter\def\csname GW250304_062245_CWBIFAR\endcsname{\reviewed{\text{--}}}
\expandafter\def\csname GW250313_022623_CWBIFAR\endcsname{\reviewed{\text{--}}}
\expandafter\def\csname GW250315_015805_CWBIFAR\endcsname{\reviewed{\text{--}}}
\expandafter\def\csname GW250319_062536_CWBIFAR\endcsname{\reviewed{\text{--}}}
\expandafter\def\csname GW250319_125814_CWBIFAR\endcsname{\reviewed{\text{--}}}
\expandafter\def\csname GW250321_024326_CWBIFAR\endcsname{\reviewed{\ensuremath{0.014}}}
\expandafter\def\csname GW250326_015406_CWBIFAR\endcsname{\reviewed{\ensuremath{190}}}
\expandafter\def\csname GW250327_015331_CWBIFAR\endcsname{\reviewed{\text{--}}}
\expandafter\def\csname GW250328_054027_CWBIFAR\endcsname{\reviewed{\ensuremath{1.1 \times 10^{3}}}}
\expandafter\def\csname GW250331_013448_CWBIFAR\endcsname{\reviewed{\ensuremath{1.1 \times 10^{3}}}}
\expandafter\def\csname GW250619_203353_CWBIFAR\endcsname{\reviewed{\text{--}}}
\expandafter\def\csname GW250628_182319_CWBIFAR\endcsname{\reviewed{\ensuremath{0.012}}}
\expandafter\def\csname GW250629_055036_CWBIFAR\endcsname{\reviewed{\ensuremath{450}}}
\expandafter\def\csname GW250629_121304_CWBIFAR\endcsname{\reviewed{\ensuremath{130}}}
\expandafter\def\csname GW250701_203440_CWBIFAR\endcsname{\reviewed{\text{--}}}
\expandafter\def\csname GW250701_231746_CWBIFAR\endcsname{\reviewed{\text{--}}}
\expandafter\def\csname GW250702_133200_CWBIFAR\endcsname{\reviewed{\ensuremath{0.059}}}
\expandafter\def\csname GW250704_043048_CWBIFAR\endcsname{\reviewed{\ensuremath{0.91}}}
\expandafter\def\csname GW250704_132820_CWBIFAR\endcsname{\reviewed{\ensuremath{0.13}}}
\expandafter\def\csname GW250705_162956_CWBIFAR\endcsname{\reviewed{\text{--}}}
\expandafter\def\csname GW250711_032725_CWBIFAR\endcsname{\reviewed{\ensuremath{0.14}}}
\expandafter\def\csname GW250711_064646_CWBIFAR\endcsname{\reviewed{\ensuremath{0.12}}}
\expandafter\def\csname GW250712_142532_CWBIFAR\endcsname{\reviewed{\ensuremath{93}}}
\expandafter\def\csname GW250717_090104_CWBIFAR\endcsname{\reviewed{\ensuremath{0.084}}}
\expandafter\def\csname GW250725_040944_CWBIFAR\endcsname{\reviewed{\text{--}}}
\expandafter\def\csname GW250725_042050_CWBIFAR\endcsname{\reviewed{\ensuremath{1.1}}}
\expandafter\def\csname GW250726_082815_CWBIFAR\endcsname{\reviewed{\ensuremath{840}}}
\expandafter\def\csname GW250727_180329_CWBIFAR\endcsname{\reviewed{\ensuremath{840}}}
\expandafter\def\csname GW250727_200148_CWBIFAR\endcsname{\reviewed{\ensuremath{120}}}
\expandafter\def\csname GW250727_220426_CWBIFAR\endcsname{\reviewed{\ensuremath{0.0015}}}
\expandafter\def\csname GW250802_202512_CWBIFAR\endcsname{\reviewed{\ensuremath{0.0037}}}
\expandafter\def\csname GW250802_223937_CWBIFAR\endcsname{\reviewed{\text{--}}}
\expandafter\def\csname GW250804_005531_CWBIFAR\endcsname{\reviewed{\text{--}}}
\expandafter\def\csname GW250805_134908_CWBIFAR\endcsname{\reviewed{\text{--}}}
\expandafter\def\csname GW250806_074831_CWBIFAR\endcsname{\reviewed{\text{--}}}
\expandafter\def\csname GW250810_024336_CWBIFAR\endcsname{\reviewed{\text{--}}}
\expandafter\def\csname GW250810_091103_CWBIFAR\endcsname{\reviewed{\text{--}}}
\expandafter\def\csname GW250810_142357_CWBIFAR\endcsname{\reviewed{\text{--}}}
\expandafter\def\csname GW250813_021200_CWBIFAR\endcsname{\reviewed{\ensuremath{1.0 \times 10^{3}}}}
\expandafter\def\csname GW250815_155141_CWBIFAR\endcsname{\reviewed{\ensuremath{0.14}}}
\expandafter\def\csname GW250816_090243_CWBIFAR\endcsname{\reviewed{\text{--}}}
\expandafter\def\csname GW250818_020858_CWBIFAR\endcsname{\reviewed{\text{--}}}
\expandafter\def\csname GW250827_012757_CWBIFAR\endcsname{\reviewed{\ensuremath{1.0 \times 10^{3}}}}
\expandafter\def\csname GW250827_224940_CWBIFAR\endcsname{\reviewed{\text{--}}}
\expandafter\def\csname GW250830_032709_CWBIFAR\endcsname{\reviewed{\ensuremath{1.0 \times 10^{3}}}}
\expandafter\def\csname GW250830_102418_CWBIFAR\endcsname{\reviewed{\ensuremath{1.0 \times 10^{3}}}}
\expandafter\def\csname GW250901_185941_CWBIFAR\endcsname{\reviewed{\ensuremath{0.026}}}
\expandafter\def\csname GW250903_191818_CWBIFAR\endcsname{\reviewed{\text{--}}}
\expandafter\def\csname GW250904_033307_CWBIFAR\endcsname{\reviewed{\ensuremath{1.0 \times 10^{3}}}}
\expandafter\def\csname GW250904_102208_CWBIFAR\endcsname{\reviewed{\ensuremath{1.0 \times 10^{3}}}}
\expandafter\def\csname GW250904_134952_CWBIFAR\endcsname{\reviewed{\ensuremath{1.0 \times 10^{3}}}}
\expandafter\def\csname GW250906_122359_CWBIFAR\endcsname{\reviewed{\ensuremath{0.086}}}
\expandafter\def\csname GW250908_143428_CWBIFAR\endcsname{\reviewed{\text{--}}}
\expandafter\def\csname GW250911_074639_CWBIFAR\endcsname{\reviewed{\text{--}}}
\expandafter\def\csname GW250912_064008_CWBIFAR\endcsname{\reviewed{\text{--}}}
\expandafter\def\csname GW250912_200417_CWBIFAR\endcsname{\reviewed{\text{--}}}
\expandafter\def\csname GW250917_132154_CWBIFAR\endcsname{\reviewed{\text{--}}}
\expandafter\def\csname GW250926_021111_CWBIFAR\endcsname{\reviewed{\text{--}}}
\expandafter\def\csname GW250927_152448_CWBIFAR\endcsname{\reviewed{\ensuremath{0.0064}}}
\expandafter\def\csname GW250927_173041_CWBIFAR\endcsname{\reviewed{\text{--}}}
\expandafter\def\csname GW250929_002732_CWBIFAR\endcsname{\reviewed{\ensuremath{74}}}
\expandafter\def\csname GW250929_024108_CWBIFAR\endcsname{\reviewed{\ensuremath{0.21}}}
\expandafter\def\csname GW251006_233717_CWBIFAR\endcsname{\reviewed{\ensuremath{0.0074}}}
\expandafter\def\csname GW251007_073016_CWBIFAR\endcsname{\reviewed{\text{--}}}
\expandafter\def\csname GW251013_024414_CWBIFAR\endcsname{\reviewed{\ensuremath{1.0 \times 10^{3}}}}
\expandafter\def\csname GW251014_113323_CWBIFAR\endcsname{\reviewed{\ensuremath{1.0 \times 10^{3}}}}
\expandafter\def\csname GW251016_125505_CWBIFAR\endcsname{\reviewed{\text{--}}}
\expandafter\def\csname GW251018_152547_CWBIFAR\endcsname{\reviewed{\ensuremath{1.0 \times 10^{3}}}}
\expandafter\def\csname GW251021_032215_CWBIFAR\endcsname{\reviewed{\ensuremath{1.0 \times 10^{3}}}}
\expandafter\def\csname GW251026_211605_CWBIFAR\endcsname{\reviewed{\ensuremath{500}}}
\expandafter\def\csname GW251031_185915_CWBIFAR\endcsname{\reviewed{\ensuremath{850}}}
\expandafter\def\csname GW251103_220526_CWBIFAR\endcsname{\reviewed{\ensuremath{420}}}
\expandafter\def\csname GW251105_125919_CWBIFAR\endcsname{\reviewed{\ensuremath{850}}}
\expandafter\def\csname GW251108_103243_CWBIFAR\endcsname{\reviewed{\text{--}}}
\expandafter\def\csname GW251108_173726_CWBIFAR\endcsname{\reviewed{\ensuremath{0.18}}}
\expandafter\def\csname GW251108_191328_CWBIFAR\endcsname{\reviewed{\ensuremath{850}}}
\expandafter\def\csname GW251110_054357_CWBIFAR\endcsname{\reviewed{\ensuremath{0.19}}}
\expandafter\def\csname GW251116_232221_CWBIFAR\endcsname{\reviewed{\ensuremath{850}}}
\expandafter\def\csname GW251117_213833_CWBIFAR\endcsname{\reviewed{\ensuremath{850}}}

\expandafter\def\csname GW250129_035022_CWBSNR\endcsname{\reviewed{\ensuremath{7.9}}}
\expandafter\def\csname GW250129_170803_CWBSNR\endcsname{\reviewed{\text{--}}}
\expandafter\def\csname GW250131_031041_CWBSNR\endcsname{\reviewed{\text{--}}}
\expandafter\def\csname GW250202_184902_CWBSNR\endcsname{\reviewed{\text{--}}}
\expandafter\def\csname GW250204_052240_CWBSNR\endcsname{\reviewed{\text{--}}}
\expandafter\def\csname GW250204_055259_CWBSNR\endcsname{\reviewed{\ensuremath{11.9}}}
\expandafter\def\csname GW250205_103541_CWBSNR\endcsname{\reviewed{\ensuremath{8.2}}}
\expandafter\def\csname GW250205_215215_CWBSNR\endcsname{\reviewed{\ensuremath{10.5}}}
\expandafter\def\csname GW250206_212530_CWBSNR\endcsname{\reviewed{\text{--}}}
\expandafter\def\csname GW250207_115645_CWBSNR\endcsname{\reviewed{\text{--}}}
\expandafter\def\csname GW250207_160944_CWBSNR\endcsname{\reviewed{\ensuremath{8.6}}}
\expandafter\def\csname GW250208_035106_CWBSNR\endcsname{\reviewed{\text{--}}}
\expandafter\def\csname GW250208_112702_CWBSNR\endcsname{\reviewed{\ensuremath{9.1}}}
\expandafter\def\csname GW250209_211438_CWBSNR\endcsname{\reviewed{\text{--}}}
\expandafter\def\csname GW250210_123213_CWBSNR\endcsname{\reviewed{\text{--}}}
\expandafter\def\csname GW250211_022546_CWBSNR\endcsname{\reviewed{\ensuremath{9.9}}}
\expandafter\def\csname GW250211_043543_CWBSNR\endcsname{\reviewed{\ensuremath{8.2}}}
\expandafter\def\csname GW250213_151127_CWBSNR\endcsname{\reviewed{\text{--}}}
\expandafter\def\csname GW250226_224838_CWBSNR\endcsname{\reviewed{\ensuremath{11.2}}}
\expandafter\def\csname GW250227_001245_CWBSNR\endcsname{\reviewed{\text{--}}}
\expandafter\def\csname GW250228_013839_CWBSNR\endcsname{\reviewed{\text{--}}}
\expandafter\def\csname GW250304_014131_CWBSNR\endcsname{\reviewed{\text{--}}}
\expandafter\def\csname GW250304_062245_CWBSNR\endcsname{\reviewed{\text{--}}}
\expandafter\def\csname GW250313_022623_CWBSNR\endcsname{\reviewed{\text{--}}}
\expandafter\def\csname GW250315_015805_CWBSNR\endcsname{\reviewed{\text{--}}}
\expandafter\def\csname GW250319_062536_CWBSNR\endcsname{\reviewed{\text{--}}}
\expandafter\def\csname GW250319_125814_CWBSNR\endcsname{\reviewed{\text{--}}}
\expandafter\def\csname GW250321_024326_CWBSNR\endcsname{\reviewed{\ensuremath{8.7}}}
\expandafter\def\csname GW250326_015406_CWBSNR\endcsname{\reviewed{\ensuremath{10.3}}}
\expandafter\def\csname GW250327_015331_CWBSNR\endcsname{\reviewed{\text{--}}}
\expandafter\def\csname GW250328_054027_CWBSNR\endcsname{\reviewed{\ensuremath{25.6}}}
\expandafter\def\csname GW250331_013448_CWBSNR\endcsname{\reviewed{\ensuremath{23.3}}}
\expandafter\def\csname GW250619_203353_CWBSNR\endcsname{\reviewed{\text{--}}}
\expandafter\def\csname GW250628_182319_CWBSNR\endcsname{\reviewed{\ensuremath{9.4}}}
\expandafter\def\csname GW250629_055036_CWBSNR\endcsname{\reviewed{\ensuremath{9.9}}}
\expandafter\def\csname GW250629_121304_CWBSNR\endcsname{\reviewed{\ensuremath{10.8}}}
\expandafter\def\csname GW250701_203440_CWBSNR\endcsname{\reviewed{\text{--}}}
\expandafter\def\csname GW250701_231746_CWBSNR\endcsname{\reviewed{\text{--}}}
\expandafter\def\csname GW250702_133200_CWBSNR\endcsname{\reviewed{\ensuremath{8.8}}}
\expandafter\def\csname GW250704_043048_CWBSNR\endcsname{\reviewed{\ensuremath{10.6}}}
\expandafter\def\csname GW250704_132820_CWBSNR\endcsname{\reviewed{\ensuremath{8.2}}}
\expandafter\def\csname GW250705_162956_CWBSNR\endcsname{\reviewed{\text{--}}}
\expandafter\def\csname GW250711_032725_CWBSNR\endcsname{\reviewed{\ensuremath{8.7}}}
\expandafter\def\csname GW250711_064646_CWBSNR\endcsname{\reviewed{\ensuremath{9.9}}}
\expandafter\def\csname GW250712_142532_CWBSNR\endcsname{\reviewed{\ensuremath{11.5}}}
\expandafter\def\csname GW250717_090104_CWBSNR\endcsname{\reviewed{\ensuremath{8.5}}}
\expandafter\def\csname GW250725_040944_CWBSNR\endcsname{\reviewed{\text{--}}}
\expandafter\def\csname GW250725_042050_CWBSNR\endcsname{\reviewed{\ensuremath{9.1}}}
\expandafter\def\csname GW250726_082815_CWBSNR\endcsname{\reviewed{\ensuremath{11.5}}}
\expandafter\def\csname GW250727_180329_CWBSNR\endcsname{\reviewed{\ensuremath{15.8}}}
\expandafter\def\csname GW250727_200148_CWBSNR\endcsname{\reviewed{\ensuremath{9.9}}}
\expandafter\def\csname GW250727_220426_CWBSNR\endcsname{\reviewed{\ensuremath{10.8}}}
\expandafter\def\csname GW250802_202512_CWBSNR\endcsname{\reviewed{\ensuremath{9.6}}}
\expandafter\def\csname GW250802_223937_CWBSNR\endcsname{\reviewed{\text{--}}}
\expandafter\def\csname GW250804_005531_CWBSNR\endcsname{\reviewed{\text{--}}}
\expandafter\def\csname GW250805_134908_CWBSNR\endcsname{\reviewed{\text{--}}}
\expandafter\def\csname GW250806_074831_CWBSNR\endcsname{\reviewed{\text{--}}}
\expandafter\def\csname GW250810_024336_CWBSNR\endcsname{\reviewed{\text{--}}}
\expandafter\def\csname GW250810_091103_CWBSNR\endcsname{\reviewed{\text{--}}}
\expandafter\def\csname GW250810_142357_CWBSNR\endcsname{\reviewed{\text{--}}}
\expandafter\def\csname GW250813_021200_CWBSNR\endcsname{\reviewed{\ensuremath{21.5}}}
\expandafter\def\csname GW250815_155141_CWBSNR\endcsname{\reviewed{\ensuremath{8.1}}}
\expandafter\def\csname GW250816_090243_CWBSNR\endcsname{\reviewed{\text{--}}}
\expandafter\def\csname GW250818_020858_CWBSNR\endcsname{\reviewed{\text{--}}}
\expandafter\def\csname GW250827_012757_CWBSNR\endcsname{\reviewed{\ensuremath{12.1}}}
\expandafter\def\csname GW250827_224940_CWBSNR\endcsname{\reviewed{\text{--}}}
\expandafter\def\csname GW250830_032709_CWBSNR\endcsname{\reviewed{\ensuremath{11.9}}}
\expandafter\def\csname GW250830_102418_CWBSNR\endcsname{\reviewed{\ensuremath{17.4}}}
\expandafter\def\csname GW250901_185941_CWBSNR\endcsname{\reviewed{\ensuremath{9.6}}}
\expandafter\def\csname GW250903_191818_CWBSNR\endcsname{\reviewed{\text{--}}}
\expandafter\def\csname GW250904_033307_CWBSNR\endcsname{\reviewed{\ensuremath{12.0}}}
\expandafter\def\csname GW250904_102208_CWBSNR\endcsname{\reviewed{\ensuremath{13.5}}}
\expandafter\def\csname GW250904_134952_CWBSNR\endcsname{\reviewed{\ensuremath{12.5}}}
\expandafter\def\csname GW250906_122359_CWBSNR\endcsname{\reviewed{\ensuremath{9.7}}}
\expandafter\def\csname GW250908_143428_CWBSNR\endcsname{\reviewed{\text{--}}}
\expandafter\def\csname GW250911_074639_CWBSNR\endcsname{\reviewed{\text{--}}}
\expandafter\def\csname GW250912_064008_CWBSNR\endcsname{\reviewed{\text{--}}}
\expandafter\def\csname GW250912_200417_CWBSNR\endcsname{\reviewed{\text{--}}}
\expandafter\def\csname GW250917_132154_CWBSNR\endcsname{\reviewed{\text{--}}}
\expandafter\def\csname GW250926_021111_CWBSNR\endcsname{\reviewed{\text{--}}}
\expandafter\def\csname GW250927_152448_CWBSNR\endcsname{\reviewed{\ensuremath{7.7}}}
\expandafter\def\csname GW250927_173041_CWBSNR\endcsname{\reviewed{\text{--}}}
\expandafter\def\csname GW250929_002732_CWBSNR\endcsname{\reviewed{\ensuremath{10.4}}}
\expandafter\def\csname GW250929_024108_CWBSNR\endcsname{\reviewed{\ensuremath{9.2}}}
\expandafter\def\csname GW251006_233717_CWBSNR\endcsname{\reviewed{\ensuremath{9.1}}}
\expandafter\def\csname GW251007_073016_CWBSNR\endcsname{\reviewed{\text{--}}}
\expandafter\def\csname GW251013_024414_CWBSNR\endcsname{\reviewed{\ensuremath{13.2}}}
\expandafter\def\csname GW251014_113323_CWBSNR\endcsname{\reviewed{\ensuremath{21.8}}}
\expandafter\def\csname GW251016_125505_CWBSNR\endcsname{\reviewed{\text{--}}}
\expandafter\def\csname GW251018_152547_CWBSNR\endcsname{\reviewed{\ensuremath{12.8}}}
\expandafter\def\csname GW251021_032215_CWBSNR\endcsname{\reviewed{\ensuremath{10.9}}}
\expandafter\def\csname GW251026_211605_CWBSNR\endcsname{\reviewed{\ensuremath{11.6}}}
\expandafter\def\csname GW251031_185915_CWBSNR\endcsname{\reviewed{\ensuremath{13.5}}}
\expandafter\def\csname GW251103_220526_CWBSNR\endcsname{\reviewed{\ensuremath{11.2}}}
\expandafter\def\csname GW251105_125919_CWBSNR\endcsname{\reviewed{\ensuremath{13.6}}}
\expandafter\def\csname GW251108_103243_CWBSNR\endcsname{\reviewed{\text{--}}}
\expandafter\def\csname GW251108_173726_CWBSNR\endcsname{\reviewed{\ensuremath{10.1}}}
\expandafter\def\csname GW251108_191328_CWBSNR\endcsname{\reviewed{\ensuremath{10.6}}}
\expandafter\def\csname GW251110_054357_CWBSNR\endcsname{\reviewed{\ensuremath{9.6}}}
\expandafter\def\csname GW251116_232221_CWBSNR\endcsname{\reviewed{\ensuremath{19.8}}}
\expandafter\def\csname GW251117_213833_CWBSNR\endcsname{\reviewed{\ensuremath{13.1}}}
\newcommand{\CWBSNR}[1]{\csname #1_CWBSNR\endcsname}

\expandafter\def\csname GW250129_035022_CWBLIVINGSTONSNR\endcsname{\reviewed{\ensuremath{5.6}}}
\expandafter\def\csname GW250129_170803_CWBLIVINGSTONSNR\endcsname{\reviewed{\text{--}}}
\expandafter\def\csname GW250131_031041_CWBLIVINGSTONSNR\endcsname{\reviewed{\text{--}}}
\expandafter\def\csname GW250202_184902_CWBLIVINGSTONSNR\endcsname{\reviewed{\text{--}}}
\expandafter\def\csname GW250204_052240_CWBLIVINGSTONSNR\endcsname{\reviewed{\text{--}}}
\expandafter\def\csname GW250204_055259_CWBLIVINGSTONSNR\endcsname{\reviewed{\ensuremath{8.1}}}
\expandafter\def\csname GW250205_103541_CWBLIVINGSTONSNR\endcsname{\reviewed{\ensuremath{6.3}}}
\expandafter\def\csname GW250205_215215_CWBLIVINGSTONSNR\endcsname{\reviewed{\ensuremath{5.9}}}
\expandafter\def\csname GW250206_212530_CWBLIVINGSTONSNR\endcsname{\reviewed{\text{--}}}
\expandafter\def\csname GW250207_115645_CWBLIVINGSTONSNR\endcsname{\reviewed{\text{--}}}
\expandafter\def\csname GW250207_160944_CWBLIVINGSTONSNR\endcsname{\reviewed{\ensuremath{6.2}}}
\expandafter\def\csname GW250208_035106_CWBLIVINGSTONSNR\endcsname{\reviewed{\text{--}}}
\expandafter\def\csname GW250208_112702_CWBLIVINGSTONSNR\endcsname{\reviewed{\ensuremath{7.4}}}
\expandafter\def\csname GW250209_211438_CWBLIVINGSTONSNR\endcsname{\reviewed{\text{--}}}
\expandafter\def\csname GW250210_123213_CWBLIVINGSTONSNR\endcsname{\reviewed{\text{--}}}
\expandafter\def\csname GW250211_022546_CWBLIVINGSTONSNR\endcsname{\reviewed{\ensuremath{7.6}}}
\expandafter\def\csname GW250211_043543_CWBLIVINGSTONSNR\endcsname{\reviewed{\ensuremath{6.4}}}
\expandafter\def\csname GW250213_151127_CWBLIVINGSTONSNR\endcsname{\reviewed{\text{--}}}
\expandafter\def\csname GW250226_224838_CWBLIVINGSTONSNR\endcsname{\reviewed{\ensuremath{7.4}}}
\expandafter\def\csname GW250227_001245_CWBLIVINGSTONSNR\endcsname{\reviewed{\text{--}}}
\expandafter\def\csname GW250228_013839_CWBLIVINGSTONSNR\endcsname{\reviewed{\text{--}}}
\expandafter\def\csname GW250304_014131_CWBLIVINGSTONSNR\endcsname{\reviewed{\text{--}}}
\expandafter\def\csname GW250304_062245_CWBLIVINGSTONSNR\endcsname{\reviewed{\text{--}}}
\expandafter\def\csname GW250313_022623_CWBLIVINGSTONSNR\endcsname{\reviewed{\text{--}}}
\expandafter\def\csname GW250315_015805_CWBLIVINGSTONSNR\endcsname{\reviewed{\text{--}}}
\expandafter\def\csname GW250319_062536_CWBLIVINGSTONSNR\endcsname{\reviewed{\text{--}}}
\expandafter\def\csname GW250319_125814_CWBLIVINGSTONSNR\endcsname{\reviewed{\text{--}}}
\expandafter\def\csname GW250321_024326_CWBLIVINGSTONSNR\endcsname{\reviewed{\ensuremath{7.0}}}
\expandafter\def\csname GW250326_015406_CWBLIVINGSTONSNR\endcsname{\reviewed{\ensuremath{8.1}}}
\expandafter\def\csname GW250327_015331_CWBLIVINGSTONSNR\endcsname{\reviewed{\text{--}}}
\expandafter\def\csname GW250328_054027_CWBLIVINGSTONSNR\endcsname{\reviewed{\ensuremath{18.6}}}
\expandafter\def\csname GW250331_013448_CWBLIVINGSTONSNR\endcsname{\reviewed{\ensuremath{9.9}}}
\expandafter\def\csname GW250619_203353_CWBLIVINGSTONSNR\endcsname{\reviewed{\text{--}}}
\expandafter\def\csname GW250628_182319_CWBLIVINGSTONSNR\endcsname{\reviewed{\ensuremath{6.3}}}
\expandafter\def\csname GW250629_055036_CWBLIVINGSTONSNR\endcsname{\reviewed{\ensuremath{7.5}}}
\expandafter\def\csname GW250629_121304_CWBLIVINGSTONSNR\endcsname{\reviewed{\ensuremath{8.5}}}
\expandafter\def\csname GW250701_203440_CWBLIVINGSTONSNR\endcsname{\reviewed{\text{--}}}
\expandafter\def\csname GW250701_231746_CWBLIVINGSTONSNR\endcsname{\reviewed{\text{--}}}
\expandafter\def\csname GW250702_133200_CWBLIVINGSTONSNR\endcsname{\reviewed{\ensuremath{5.8}}}
\expandafter\def\csname GW250704_043048_CWBLIVINGSTONSNR\endcsname{\reviewed{\ensuremath{8.6}}}
\expandafter\def\csname GW250704_132820_CWBLIVINGSTONSNR\endcsname{\reviewed{\ensuremath{5.2}}}
\expandafter\def\csname GW250705_162956_CWBLIVINGSTONSNR\endcsname{\reviewed{\text{--}}}
\expandafter\def\csname GW250711_032725_CWBLIVINGSTONSNR\endcsname{\reviewed{\ensuremath{5.7}}}
\expandafter\def\csname GW250711_064646_CWBLIVINGSTONSNR\endcsname{\reviewed{\ensuremath{6.5}}}
\expandafter\def\csname GW250712_142532_CWBLIVINGSTONSNR\endcsname{\reviewed{\ensuremath{6.0}}}
\expandafter\def\csname GW250717_090104_CWBLIVINGSTONSNR\endcsname{\reviewed{\ensuremath{6.3}}}
\expandafter\def\csname GW250725_040944_CWBLIVINGSTONSNR\endcsname{\reviewed{\text{--}}}
\expandafter\def\csname GW250725_042050_CWBLIVINGSTONSNR\endcsname{\reviewed{\ensuremath{7.0}}}
\expandafter\def\csname GW250726_082815_CWBLIVINGSTONSNR\endcsname{\reviewed{\ensuremath{6.9}}}
\expandafter\def\csname GW250727_180329_CWBLIVINGSTONSNR\endcsname{\reviewed{\ensuremath{12.6}}}
\expandafter\def\csname GW250727_200148_CWBLIVINGSTONSNR\endcsname{\reviewed{\ensuremath{7.1}}}
\expandafter\def\csname GW250727_220426_CWBLIVINGSTONSNR\endcsname{\reviewed{\ensuremath{7.0}}}
\expandafter\def\csname GW250802_202512_CWBLIVINGSTONSNR\endcsname{\reviewed{\ensuremath{5.7}}}
\expandafter\def\csname GW250802_223937_CWBLIVINGSTONSNR\endcsname{\reviewed{\text{--}}}
\expandafter\def\csname GW250804_005531_CWBLIVINGSTONSNR\endcsname{\reviewed{\text{--}}}
\expandafter\def\csname GW250805_134908_CWBLIVINGSTONSNR\endcsname{\reviewed{\text{--}}}
\expandafter\def\csname GW250806_074831_CWBLIVINGSTONSNR\endcsname{\reviewed{\text{--}}}
\expandafter\def\csname GW250810_024336_CWBLIVINGSTONSNR\endcsname{\reviewed{\text{--}}}
\expandafter\def\csname GW250810_091103_CWBLIVINGSTONSNR\endcsname{\reviewed{\text{--}}}
\expandafter\def\csname GW250810_142357_CWBLIVINGSTONSNR\endcsname{\reviewed{\text{--}}}
\expandafter\def\csname GW250813_021200_CWBLIVINGSTONSNR\endcsname{\reviewed{\ensuremath{12.2}}}
\expandafter\def\csname GW250815_155141_CWBLIVINGSTONSNR\endcsname{\reviewed{\ensuremath{5.2}}}
\expandafter\def\csname GW250816_090243_CWBLIVINGSTONSNR\endcsname{\reviewed{\text{--}}}
\expandafter\def\csname GW250818_020858_CWBLIVINGSTONSNR\endcsname{\reviewed{\text{--}}}
\expandafter\def\csname GW250827_012757_CWBLIVINGSTONSNR\endcsname{\reviewed{\ensuremath{7.5}}}
\expandafter\def\csname GW250827_224940_CWBLIVINGSTONSNR\endcsname{\reviewed{\text{--}}}
\expandafter\def\csname GW250830_032709_CWBLIVINGSTONSNR\endcsname{\reviewed{\ensuremath{8.4}}}
\expandafter\def\csname GW250830_102418_CWBLIVINGSTONSNR\endcsname{\reviewed{\ensuremath{11.2}}}
\expandafter\def\csname GW250901_185941_CWBLIVINGSTONSNR\endcsname{\reviewed{\ensuremath{7.9}}}
\expandafter\def\csname GW250903_191818_CWBLIVINGSTONSNR\endcsname{\reviewed{\text{--}}}
\expandafter\def\csname GW250904_033307_CWBLIVINGSTONSNR\endcsname{\reviewed{\ensuremath{8.1}}}
\expandafter\def\csname GW250904_102208_CWBLIVINGSTONSNR\endcsname{\reviewed{\ensuremath{10.5}}}
\expandafter\def\csname GW250904_134952_CWBLIVINGSTONSNR\endcsname{\reviewed{\ensuremath{9.2}}}
\expandafter\def\csname GW250906_122359_CWBLIVINGSTONSNR\endcsname{\reviewed{\ensuremath{6.7}}}
\expandafter\def\csname GW250908_143428_CWBLIVINGSTONSNR\endcsname{\reviewed{\text{--}}}
\expandafter\def\csname GW250911_074639_CWBLIVINGSTONSNR\endcsname{\reviewed{\text{--}}}
\expandafter\def\csname GW250912_064008_CWBLIVINGSTONSNR\endcsname{\reviewed{\text{--}}}
\expandafter\def\csname GW250912_200417_CWBLIVINGSTONSNR\endcsname{\reviewed{\text{--}}}
\expandafter\def\csname GW250917_132154_CWBLIVINGSTONSNR\endcsname{\reviewed{\text{--}}}
\expandafter\def\csname GW250926_021111_CWBLIVINGSTONSNR\endcsname{\reviewed{\text{--}}}
\expandafter\def\csname GW250927_152448_CWBLIVINGSTONSNR\endcsname{\reviewed{\ensuremath{5.7}}}
\expandafter\def\csname GW250927_173041_CWBLIVINGSTONSNR\endcsname{\reviewed{\text{--}}}
\expandafter\def\csname GW250929_002732_CWBLIVINGSTONSNR\endcsname{\reviewed{\ensuremath{7.1}}}
\expandafter\def\csname GW250929_024108_CWBLIVINGSTONSNR\endcsname{\reviewed{\ensuremath{5.3}}}
\expandafter\def\csname GW251006_233717_CWBLIVINGSTONSNR\endcsname{\reviewed{\ensuremath{6.4}}}
\expandafter\def\csname GW251007_073016_CWBLIVINGSTONSNR\endcsname{\reviewed{\text{--}}}
\expandafter\def\csname GW251013_024414_CWBLIVINGSTONSNR\endcsname{\reviewed{\ensuremath{9.8}}}
\expandafter\def\csname GW251014_113323_CWBLIVINGSTONSNR\endcsname{\reviewed{\ensuremath{17.7}}}
\expandafter\def\csname GW251016_125505_CWBLIVINGSTONSNR\endcsname{\reviewed{\text{--}}}
\expandafter\def\csname GW251018_152547_CWBLIVINGSTONSNR\endcsname{\reviewed{\ensuremath{9.4}}}
\expandafter\def\csname GW251021_032215_CWBLIVINGSTONSNR\endcsname{\reviewed{\ensuremath{7.3}}}
\expandafter\def\csname GW251026_211605_CWBLIVINGSTONSNR\endcsname{\reviewed{\ensuremath{7.6}}}
\expandafter\def\csname GW251031_185915_CWBLIVINGSTONSNR\endcsname{\reviewed{\ensuremath{7.1}}}
\expandafter\def\csname GW251103_220526_CWBLIVINGSTONSNR\endcsname{\reviewed{\ensuremath{7.9}}}
\expandafter\def\csname GW251105_125919_CWBLIVINGSTONSNR\endcsname{\reviewed{\ensuremath{10.3}}}
\expandafter\def\csname GW251108_103243_CWBLIVINGSTONSNR\endcsname{\reviewed{\text{--}}}
\expandafter\def\csname GW251108_173726_CWBLIVINGSTONSNR\endcsname{\reviewed{\ensuremath{7.3}}}
\expandafter\def\csname GW251108_191328_CWBLIVINGSTONSNR\endcsname{\reviewed{\ensuremath{8.0}}}
\expandafter\def\csname GW251110_054357_CWBLIVINGSTONSNR\endcsname{\reviewed{\ensuremath{6.7}}}
\expandafter\def\csname GW251116_232221_CWBLIVINGSTONSNR\endcsname{\reviewed{\ensuremath{15.0}}}
\expandafter\def\csname GW251117_213833_CWBLIVINGSTONSNR\endcsname{\reviewed{\ensuremath{8.4}}}
\newcommand{\CWBLIVINGSTONSNR}[1]{\csname #1_CWBLIVINGSTONSNR\endcsname}

\expandafter\def\csname GW250129_035022_CWBHANFORDSNR\endcsname{\reviewed{\ensuremath{5.5}}}
\expandafter\def\csname GW250129_170803_CWBHANFORDSNR\endcsname{\reviewed{\text{--}}}
\expandafter\def\csname GW250131_031041_CWBHANFORDSNR\endcsname{\reviewed{\text{--}}}
\expandafter\def\csname GW250202_184902_CWBHANFORDSNR\endcsname{\reviewed{\text{--}}}
\expandafter\def\csname GW250204_052240_CWBHANFORDSNR\endcsname{\reviewed{\text{--}}}
\expandafter\def\csname GW250204_055259_CWBHANFORDSNR\endcsname{\reviewed{\ensuremath{8.7}}}
\expandafter\def\csname GW250205_103541_CWBHANFORDSNR\endcsname{\reviewed{\ensuremath{5.3}}}
\expandafter\def\csname GW250205_215215_CWBHANFORDSNR\endcsname{\reviewed{\ensuremath{8.7}}}
\expandafter\def\csname GW250206_212530_CWBHANFORDSNR\endcsname{\reviewed{\text{--}}}
\expandafter\def\csname GW250207_115645_CWBHANFORDSNR\endcsname{\reviewed{\text{--}}}
\expandafter\def\csname GW250207_160944_CWBHANFORDSNR\endcsname{\reviewed{\ensuremath{5.9}}}
\expandafter\def\csname GW250208_035106_CWBHANFORDSNR\endcsname{\reviewed{\text{--}}}
\expandafter\def\csname GW250208_112702_CWBHANFORDSNR\endcsname{\reviewed{\ensuremath{5.3}}}
\expandafter\def\csname GW250209_211438_CWBHANFORDSNR\endcsname{\reviewed{\text{--}}}
\expandafter\def\csname GW250210_123213_CWBHANFORDSNR\endcsname{\reviewed{\text{--}}}
\expandafter\def\csname GW250211_022546_CWBHANFORDSNR\endcsname{\reviewed{\ensuremath{6.4}}}
\expandafter\def\csname GW250211_043543_CWBHANFORDSNR\endcsname{\reviewed{\ensuremath{5.2}}}
\expandafter\def\csname GW250213_151127_CWBHANFORDSNR\endcsname{\reviewed{\text{--}}}
\expandafter\def\csname GW250226_224838_CWBHANFORDSNR\endcsname{\reviewed{\ensuremath{8.4}}}
\expandafter\def\csname GW250227_001245_CWBHANFORDSNR\endcsname{\reviewed{\text{--}}}
\expandafter\def\csname GW250228_013839_CWBHANFORDSNR\endcsname{\reviewed{\text{--}}}
\expandafter\def\csname GW250304_014131_CWBHANFORDSNR\endcsname{\reviewed{\text{--}}}
\expandafter\def\csname GW250304_062245_CWBHANFORDSNR\endcsname{\reviewed{\text{--}}}
\expandafter\def\csname GW250313_022623_CWBHANFORDSNR\endcsname{\reviewed{\text{--}}}
\expandafter\def\csname GW250315_015805_CWBHANFORDSNR\endcsname{\reviewed{\text{--}}}
\expandafter\def\csname GW250319_062536_CWBHANFORDSNR\endcsname{\reviewed{\text{--}}}
\expandafter\def\csname GW250319_125814_CWBHANFORDSNR\endcsname{\reviewed{\text{--}}}
\expandafter\def\csname GW250321_024326_CWBHANFORDSNR\endcsname{\reviewed{\ensuremath{5.1}}}
\expandafter\def\csname GW250326_015406_CWBHANFORDSNR\endcsname{\reviewed{\ensuremath{6.4}}}
\expandafter\def\csname GW250327_015331_CWBHANFORDSNR\endcsname{\reviewed{\text{--}}}
\expandafter\def\csname GW250328_054027_CWBHANFORDSNR\endcsname{\reviewed{\ensuremath{17.6}}}
\expandafter\def\csname GW250331_013448_CWBHANFORDSNR\endcsname{\reviewed{\ensuremath{21.1}}}
\expandafter\def\csname GW250619_203353_CWBHANFORDSNR\endcsname{\reviewed{\text{--}}}
\expandafter\def\csname GW250628_182319_CWBHANFORDSNR\endcsname{\reviewed{\ensuremath{7.1}}}
\expandafter\def\csname GW250629_055036_CWBHANFORDSNR\endcsname{\reviewed{\ensuremath{6.4}}}
\expandafter\def\csname GW250629_121304_CWBHANFORDSNR\endcsname{\reviewed{\ensuremath{6.7}}}
\expandafter\def\csname GW250701_203440_CWBHANFORDSNR\endcsname{\reviewed{\text{--}}}
\expandafter\def\csname GW250701_231746_CWBHANFORDSNR\endcsname{\reviewed{\text{--}}}
\expandafter\def\csname GW250702_133200_CWBHANFORDSNR\endcsname{\reviewed{\ensuremath{6.6}}}
\expandafter\def\csname GW250704_043048_CWBHANFORDSNR\endcsname{\reviewed{\ensuremath{6.3}}}
\expandafter\def\csname GW250704_132820_CWBHANFORDSNR\endcsname{\reviewed{\ensuremath{6.3}}}
\expandafter\def\csname GW250705_162956_CWBHANFORDSNR\endcsname{\reviewed{\text{--}}}
\expandafter\def\csname GW250711_032725_CWBHANFORDSNR\endcsname{\reviewed{\ensuremath{6.5}}}
\expandafter\def\csname GW250711_064646_CWBHANFORDSNR\endcsname{\reviewed{\ensuremath{7.4}}}
\expandafter\def\csname GW250712_142532_CWBHANFORDSNR\endcsname{\reviewed{\ensuremath{9.8}}}
\expandafter\def\csname GW250717_090104_CWBHANFORDSNR\endcsname{\reviewed{\ensuremath{5.7}}}
\expandafter\def\csname GW250725_040944_CWBHANFORDSNR\endcsname{\reviewed{\text{--}}}
\expandafter\def\csname GW250725_042050_CWBHANFORDSNR\endcsname{\reviewed{\ensuremath{5.8}}}
\expandafter\def\csname GW250726_082815_CWBHANFORDSNR\endcsname{\reviewed{\ensuremath{9.2}}}
\expandafter\def\csname GW250727_180329_CWBHANFORDSNR\endcsname{\reviewed{\ensuremath{9.6}}}
\expandafter\def\csname GW250727_200148_CWBHANFORDSNR\endcsname{\reviewed{\ensuremath{6.9}}}
\expandafter\def\csname GW250727_220426_CWBHANFORDSNR\endcsname{\reviewed{\ensuremath{8.2}}}
\expandafter\def\csname GW250802_202512_CWBHANFORDSNR\endcsname{\reviewed{\ensuremath{7.8}}}
\expandafter\def\csname GW250802_223937_CWBHANFORDSNR\endcsname{\reviewed{\text{--}}}
\expandafter\def\csname GW250804_005531_CWBHANFORDSNR\endcsname{\reviewed{\text{--}}}
\expandafter\def\csname GW250805_134908_CWBHANFORDSNR\endcsname{\reviewed{\text{--}}}
\expandafter\def\csname GW250806_074831_CWBHANFORDSNR\endcsname{\reviewed{\text{--}}}
\expandafter\def\csname GW250810_024336_CWBHANFORDSNR\endcsname{\reviewed{\text{--}}}
\expandafter\def\csname GW250810_091103_CWBHANFORDSNR\endcsname{\reviewed{\text{--}}}
\expandafter\def\csname GW250810_142357_CWBHANFORDSNR\endcsname{\reviewed{\text{--}}}
\expandafter\def\csname GW250813_021200_CWBHANFORDSNR\endcsname{\reviewed{\ensuremath{17.7}}}
\expandafter\def\csname GW250815_155141_CWBHANFORDSNR\endcsname{\reviewed{\ensuremath{6.3}}}
\expandafter\def\csname GW250816_090243_CWBHANFORDSNR\endcsname{\reviewed{\text{--}}}
\expandafter\def\csname GW250818_020858_CWBHANFORDSNR\endcsname{\reviewed{\text{--}}}
\expandafter\def\csname GW250827_012757_CWBHANFORDSNR\endcsname{\reviewed{\ensuremath{9.4}}}
\expandafter\def\csname GW250827_224940_CWBHANFORDSNR\endcsname{\reviewed{\text{--}}}
\expandafter\def\csname GW250830_032709_CWBHANFORDSNR\endcsname{\reviewed{\ensuremath{8.5}}}
\expandafter\def\csname GW250830_102418_CWBHANFORDSNR\endcsname{\reviewed{\ensuremath{13.3}}}
\expandafter\def\csname GW250901_185941_CWBHANFORDSNR\endcsname{\reviewed{\ensuremath{5.5}}}
\expandafter\def\csname GW250903_191818_CWBHANFORDSNR\endcsname{\reviewed{\text{--}}}
\expandafter\def\csname GW250904_033307_CWBHANFORDSNR\endcsname{\reviewed{\ensuremath{8.9}}}
\expandafter\def\csname GW250904_102208_CWBHANFORDSNR\endcsname{\reviewed{\ensuremath{8.4}}}
\expandafter\def\csname GW250904_134952_CWBHANFORDSNR\endcsname{\reviewed{\ensuremath{8.4}}}
\expandafter\def\csname GW250906_122359_CWBHANFORDSNR\endcsname{\reviewed{\ensuremath{7.0}}}
\expandafter\def\csname GW250908_143428_CWBHANFORDSNR\endcsname{\reviewed{\text{--}}}
\expandafter\def\csname GW250911_074639_CWBHANFORDSNR\endcsname{\reviewed{\text{--}}}
\expandafter\def\csname GW250912_064008_CWBHANFORDSNR\endcsname{\reviewed{\text{--}}}
\expandafter\def\csname GW250912_200417_CWBHANFORDSNR\endcsname{\reviewed{\text{--}}}
\expandafter\def\csname GW250917_132154_CWBHANFORDSNR\endcsname{\reviewed{\text{--}}}
\expandafter\def\csname GW250926_021111_CWBHANFORDSNR\endcsname{\reviewed{\text{--}}}
\expandafter\def\csname GW250927_152448_CWBHANFORDSNR\endcsname{\reviewed{\ensuremath{5.2}}}
\expandafter\def\csname GW250927_173041_CWBHANFORDSNR\endcsname{\reviewed{\text{--}}}
\expandafter\def\csname GW250929_002732_CWBHANFORDSNR\endcsname{\reviewed{\ensuremath{7.6}}}
\expandafter\def\csname GW250929_024108_CWBHANFORDSNR\endcsname{\reviewed{\ensuremath{7.5}}}
\expandafter\def\csname GW251006_233717_CWBHANFORDSNR\endcsname{\reviewed{\ensuremath{6.5}}}
\expandafter\def\csname GW251007_073016_CWBHANFORDSNR\endcsname{\reviewed{\text{--}}}
\expandafter\def\csname GW251013_024414_CWBHANFORDSNR\endcsname{\reviewed{\ensuremath{8.8}}}
\expandafter\def\csname GW251014_113323_CWBHANFORDSNR\endcsname{\reviewed{\ensuremath{12.7}}}
\expandafter\def\csname GW251016_125505_CWBHANFORDSNR\endcsname{\reviewed{\text{--}}}
\expandafter\def\csname GW251018_152547_CWBHANFORDSNR\endcsname{\reviewed{\ensuremath{8.7}}}
\expandafter\def\csname GW251021_032215_CWBHANFORDSNR\endcsname{\reviewed{\ensuremath{8.1}}}
\expandafter\def\csname GW251026_211605_CWBHANFORDSNR\endcsname{\reviewed{\ensuremath{8.8}}}
\expandafter\def\csname GW251031_185915_CWBHANFORDSNR\endcsname{\reviewed{\ensuremath{11.5}}}
\expandafter\def\csname GW251103_220526_CWBHANFORDSNR\endcsname{\reviewed{\ensuremath{7.9}}}
\expandafter\def\csname GW251105_125919_CWBHANFORDSNR\endcsname{\reviewed{\ensuremath{8.9}}}
\expandafter\def\csname GW251108_103243_CWBHANFORDSNR\endcsname{\reviewed{\text{--}}}
\expandafter\def\csname GW251108_173726_CWBHANFORDSNR\endcsname{\reviewed{\ensuremath{7.0}}}
\expandafter\def\csname GW251108_191328_CWBHANFORDSNR\endcsname{\reviewed{\ensuremath{7.1}}}
\expandafter\def\csname GW251110_054357_CWBHANFORDSNR\endcsname{\reviewed{\ensuremath{6.9}}}
\expandafter\def\csname GW251116_232221_CWBHANFORDSNR\endcsname{\reviewed{\ensuremath{12.9}}}
\expandafter\def\csname GW251117_213833_CWBHANFORDSNR\endcsname{\reviewed{\ensuremath{10.0}}}
\newcommand{\CWBHANFORDSNR}[1]{\csname #1_CWBHANFORDSNR\endcsname}

\expandafter\def\csname GW250129_035022_CWBVIRGOSNR\endcsname{\reviewed{\text{--}}}
\expandafter\def\csname GW250129_170803_CWBVIRGOSNR\endcsname{\reviewed{\text{--}}}
\expandafter\def\csname GW250131_031041_CWBVIRGOSNR\endcsname{\reviewed{\text{--}}}
\expandafter\def\csname GW250202_184902_CWBVIRGOSNR\endcsname{\reviewed{\text{--}}}
\expandafter\def\csname GW250204_052240_CWBVIRGOSNR\endcsname{\reviewed{\text{--}}}
\expandafter\def\csname GW250204_055259_CWBVIRGOSNR\endcsname{\reviewed{\text{--}}}
\expandafter\def\csname GW250205_103541_CWBVIRGOSNR\endcsname{\reviewed{\text{--}}}
\expandafter\def\csname GW250205_215215_CWBVIRGOSNR\endcsname{\reviewed{\text{--}}}
\expandafter\def\csname GW250206_212530_CWBVIRGOSNR\endcsname{\reviewed{\text{--}}}
\expandafter\def\csname GW250207_115645_CWBVIRGOSNR\endcsname{\reviewed{\text{--}}}
\expandafter\def\csname GW250207_160944_CWBVIRGOSNR\endcsname{\reviewed{\text{--}}}
\expandafter\def\csname GW250208_035106_CWBVIRGOSNR\endcsname{\reviewed{\text{--}}}
\expandafter\def\csname GW250208_112702_CWBVIRGOSNR\endcsname{\reviewed{\text{--}}}
\expandafter\def\csname GW250209_211438_CWBVIRGOSNR\endcsname{\reviewed{\text{--}}}
\expandafter\def\csname GW250210_123213_CWBVIRGOSNR\endcsname{\reviewed{\text{--}}}
\expandafter\def\csname GW250211_022546_CWBVIRGOSNR\endcsname{\reviewed{\text{--}}}
\expandafter\def\csname GW250211_043543_CWBVIRGOSNR\endcsname{\reviewed{\text{--}}}
\expandafter\def\csname GW250213_151127_CWBVIRGOSNR\endcsname{\reviewed{\text{--}}}
\expandafter\def\csname GW250226_224838_CWBVIRGOSNR\endcsname{\reviewed{\text{--}}}
\expandafter\def\csname GW250227_001245_CWBVIRGOSNR\endcsname{\reviewed{\text{--}}}
\expandafter\def\csname GW250228_013839_CWBVIRGOSNR\endcsname{\reviewed{\text{--}}}
\expandafter\def\csname GW250304_014131_CWBVIRGOSNR\endcsname{\reviewed{\text{--}}}
\expandafter\def\csname GW250304_062245_CWBVIRGOSNR\endcsname{\reviewed{\text{--}}}
\expandafter\def\csname GW250313_022623_CWBVIRGOSNR\endcsname{\reviewed{\text{--}}}
\expandafter\def\csname GW250315_015805_CWBVIRGOSNR\endcsname{\reviewed{\text{--}}}
\expandafter\def\csname GW250319_062536_CWBVIRGOSNR\endcsname{\reviewed{\text{--}}}
\expandafter\def\csname GW250319_125814_CWBVIRGOSNR\endcsname{\reviewed{\text{--}}}
\expandafter\def\csname GW250321_024326_CWBVIRGOSNR\endcsname{\reviewed{\text{--}}}
\expandafter\def\csname GW250326_015406_CWBVIRGOSNR\endcsname{\reviewed{\text{--}}}
\expandafter\def\csname GW250327_015331_CWBVIRGOSNR\endcsname{\reviewed{\text{--}}}
\expandafter\def\csname GW250328_054027_CWBVIRGOSNR\endcsname{\reviewed{\text{--}}}
\expandafter\def\csname GW250331_013448_CWBVIRGOSNR\endcsname{\reviewed{\text{--}}}
\expandafter\def\csname GW250619_203353_CWBVIRGOSNR\endcsname{\reviewed{\text{--}}}
\expandafter\def\csname GW250628_182319_CWBVIRGOSNR\endcsname{\reviewed{\text{--}}}
\expandafter\def\csname GW250629_055036_CWBVIRGOSNR\endcsname{\reviewed{\text{--}}}
\expandafter\def\csname GW250629_121304_CWBVIRGOSNR\endcsname{\reviewed{\text{--}}}
\expandafter\def\csname GW250701_203440_CWBVIRGOSNR\endcsname{\reviewed{\text{--}}}
\expandafter\def\csname GW250701_231746_CWBVIRGOSNR\endcsname{\reviewed{\text{--}}}
\expandafter\def\csname GW250702_133200_CWBVIRGOSNR\endcsname{\reviewed{\text{--}}}
\expandafter\def\csname GW250704_043048_CWBVIRGOSNR\endcsname{\reviewed{\text{--}}}
\expandafter\def\csname GW250704_132820_CWBVIRGOSNR\endcsname{\reviewed{\text{--}}}
\expandafter\def\csname GW250705_162956_CWBVIRGOSNR\endcsname{\reviewed{\text{--}}}
\expandafter\def\csname GW250711_032725_CWBVIRGOSNR\endcsname{\reviewed{\text{--}}}
\expandafter\def\csname GW250711_064646_CWBVIRGOSNR\endcsname{\reviewed{\text{--}}}
\expandafter\def\csname GW250712_142532_CWBVIRGOSNR\endcsname{\reviewed{\text{--}}}
\expandafter\def\csname GW250717_090104_CWBVIRGOSNR\endcsname{\reviewed{\text{--}}}
\expandafter\def\csname GW250725_040944_CWBVIRGOSNR\endcsname{\reviewed{\text{--}}}
\expandafter\def\csname GW250725_042050_CWBVIRGOSNR\endcsname{\reviewed{\text{--}}}
\expandafter\def\csname GW250726_082815_CWBVIRGOSNR\endcsname{\reviewed{\text{--}}}
\expandafter\def\csname GW250727_180329_CWBVIRGOSNR\endcsname{\reviewed{\text{--}}}
\expandafter\def\csname GW250727_200148_CWBVIRGOSNR\endcsname{\reviewed{\text{--}}}
\expandafter\def\csname GW250727_220426_CWBVIRGOSNR\endcsname{\reviewed{\text{--}}}
\expandafter\def\csname GW250802_202512_CWBVIRGOSNR\endcsname{\reviewed{\text{--}}}
\expandafter\def\csname GW250802_223937_CWBVIRGOSNR\endcsname{\reviewed{\text{--}}}
\expandafter\def\csname GW250804_005531_CWBVIRGOSNR\endcsname{\reviewed{\text{--}}}
\expandafter\def\csname GW250805_134908_CWBVIRGOSNR\endcsname{\reviewed{\text{--}}}
\expandafter\def\csname GW250806_074831_CWBVIRGOSNR\endcsname{\reviewed{\text{--}}}
\expandafter\def\csname GW250810_024336_CWBVIRGOSNR\endcsname{\reviewed{\text{--}}}
\expandafter\def\csname GW250810_091103_CWBVIRGOSNR\endcsname{\reviewed{\text{--}}}
\expandafter\def\csname GW250810_142357_CWBVIRGOSNR\endcsname{\reviewed{\text{--}}}
\expandafter\def\csname GW250813_021200_CWBVIRGOSNR\endcsname{\reviewed{\text{--}}}
\expandafter\def\csname GW250815_155141_CWBVIRGOSNR\endcsname{\reviewed{\text{--}}}
\expandafter\def\csname GW250816_090243_CWBVIRGOSNR\endcsname{\reviewed{\text{--}}}
\expandafter\def\csname GW250818_020858_CWBVIRGOSNR\endcsname{\reviewed{\text{--}}}
\expandafter\def\csname GW250827_012757_CWBVIRGOSNR\endcsname{\reviewed{\text{--}}}
\expandafter\def\csname GW250827_224940_CWBVIRGOSNR\endcsname{\reviewed{\text{--}}}
\expandafter\def\csname GW250830_032709_CWBVIRGOSNR\endcsname{\reviewed{\text{--}}}
\expandafter\def\csname GW250830_102418_CWBVIRGOSNR\endcsname{\reviewed{\text{--}}}
\expandafter\def\csname GW250901_185941_CWBVIRGOSNR\endcsname{\reviewed{\text{--}}}
\expandafter\def\csname GW250903_191818_CWBVIRGOSNR\endcsname{\reviewed{\text{--}}}
\expandafter\def\csname GW250904_033307_CWBVIRGOSNR\endcsname{\reviewed{\text{--}}}
\expandafter\def\csname GW250904_102208_CWBVIRGOSNR\endcsname{\reviewed{\text{--}}}
\expandafter\def\csname GW250904_134952_CWBVIRGOSNR\endcsname{\reviewed{\text{--}}}
\expandafter\def\csname GW250906_122359_CWBVIRGOSNR\endcsname{\reviewed{\text{--}}}
\expandafter\def\csname GW250908_143428_CWBVIRGOSNR\endcsname{\reviewed{\text{--}}}
\expandafter\def\csname GW250911_074639_CWBVIRGOSNR\endcsname{\reviewed{\text{--}}}
\expandafter\def\csname GW250912_064008_CWBVIRGOSNR\endcsname{\reviewed{\text{--}}}
\expandafter\def\csname GW250912_200417_CWBVIRGOSNR\endcsname{\reviewed{\text{--}}}
\expandafter\def\csname GW250917_132154_CWBVIRGOSNR\endcsname{\reviewed{\text{--}}}
\expandafter\def\csname GW250926_021111_CWBVIRGOSNR\endcsname{\reviewed{\text{--}}}
\expandafter\def\csname GW250927_152448_CWBVIRGOSNR\endcsname{\reviewed{\text{--}}}
\expandafter\def\csname GW250927_173041_CWBVIRGOSNR\endcsname{\reviewed{\text{--}}}
\expandafter\def\csname GW250929_002732_CWBVIRGOSNR\endcsname{\reviewed{\text{--}}}
\expandafter\def\csname GW250929_024108_CWBVIRGOSNR\endcsname{\reviewed{\text{--}}}
\expandafter\def\csname GW251006_233717_CWBVIRGOSNR\endcsname{\reviewed{\text{--}}}
\expandafter\def\csname GW251007_073016_CWBVIRGOSNR\endcsname{\reviewed{\text{--}}}
\expandafter\def\csname GW251013_024414_CWBVIRGOSNR\endcsname{\reviewed{\text{--}}}
\expandafter\def\csname GW251014_113323_CWBVIRGOSNR\endcsname{\reviewed{\text{--}}}
\expandafter\def\csname GW251016_125505_CWBVIRGOSNR\endcsname{\reviewed{\text{--}}}
\expandafter\def\csname GW251018_152547_CWBVIRGOSNR\endcsname{\reviewed{\text{--}}}
\expandafter\def\csname GW251021_032215_CWBVIRGOSNR\endcsname{\reviewed{\text{--}}}
\expandafter\def\csname GW251026_211605_CWBVIRGOSNR\endcsname{\reviewed{\text{--}}}
\expandafter\def\csname GW251031_185915_CWBVIRGOSNR\endcsname{\reviewed{\text{--}}}
\expandafter\def\csname GW251103_220526_CWBVIRGOSNR\endcsname{\reviewed{\text{--}}}
\expandafter\def\csname GW251105_125919_CWBVIRGOSNR\endcsname{\reviewed{\text{--}}}
\expandafter\def\csname GW251108_103243_CWBVIRGOSNR\endcsname{\reviewed{\text{--}}}
\expandafter\def\csname GW251108_173726_CWBVIRGOSNR\endcsname{\reviewed{\text{--}}}
\expandafter\def\csname GW251108_191328_CWBVIRGOSNR\endcsname{\reviewed{\text{--}}}
\expandafter\def\csname GW251110_054357_CWBVIRGOSNR\endcsname{\reviewed{\text{--}}}
\expandafter\def\csname GW251116_232221_CWBVIRGOSNR\endcsname{\reviewed{\text{--}}}
\expandafter\def\csname GW251117_213833_CWBVIRGOSNR\endcsname{\reviewed{\text{--}}}
\newcommand{\CWBVIRGOSNR}[1]{\csname #1_CWBVIRGOSNR\endcsname}

\expandafter\def\csname GW250129_035022_CWBMEETSFARTHRESH\endcsname{\reviewed{\it }}
\expandafter\def\csname GW250129_170803_CWBMEETSFARTHRESH\endcsname{\reviewed{}}
\expandafter\def\csname GW250131_031041_CWBMEETSFARTHRESH\endcsname{\reviewed{}}
\expandafter\def\csname GW250202_184902_CWBMEETSFARTHRESH\endcsname{\reviewed{}}
\expandafter\def\csname GW250204_052240_CWBMEETSFARTHRESH\endcsname{\reviewed{}}
\expandafter\def\csname GW250204_055259_CWBMEETSFARTHRESH\endcsname{\reviewed{}}
\expandafter\def\csname GW250205_103541_CWBMEETSFARTHRESH\endcsname{\reviewed{\it }}
\expandafter\def\csname GW250205_215215_CWBMEETSFARTHRESH\endcsname{\reviewed{\it }}
\expandafter\def\csname GW250206_212530_CWBMEETSFARTHRESH\endcsname{\reviewed{}}
\expandafter\def\csname GW250207_115645_CWBMEETSFARTHRESH\endcsname{\reviewed{}}
\expandafter\def\csname GW250207_160944_CWBMEETSFARTHRESH\endcsname{\reviewed{\it }}
\expandafter\def\csname GW250208_035106_CWBMEETSFARTHRESH\endcsname{\reviewed{}}
\expandafter\def\csname GW250208_112702_CWBMEETSFARTHRESH\endcsname{\reviewed{}}
\expandafter\def\csname GW250209_211438_CWBMEETSFARTHRESH\endcsname{\reviewed{}}
\expandafter\def\csname GW250210_123213_CWBMEETSFARTHRESH\endcsname{\reviewed{}}
\expandafter\def\csname GW250211_022546_CWBMEETSFARTHRESH\endcsname{\reviewed{\it }}
\expandafter\def\csname GW250211_043543_CWBMEETSFARTHRESH\endcsname{\reviewed{\it }}
\expandafter\def\csname GW250213_151127_CWBMEETSFARTHRESH\endcsname{\reviewed{}}
\expandafter\def\csname GW250226_224838_CWBMEETSFARTHRESH\endcsname{\reviewed{}}
\expandafter\def\csname GW250227_001245_CWBMEETSFARTHRESH\endcsname{\reviewed{}}
\expandafter\def\csname GW250228_013839_CWBMEETSFARTHRESH\endcsname{\reviewed{}}
\expandafter\def\csname GW250304_014131_CWBMEETSFARTHRESH\endcsname{\reviewed{}}
\expandafter\def\csname GW250304_062245_CWBMEETSFARTHRESH\endcsname{\reviewed{}}
\expandafter\def\csname GW250313_022623_CWBMEETSFARTHRESH\endcsname{\reviewed{}}
\expandafter\def\csname GW250315_015805_CWBMEETSFARTHRESH\endcsname{\reviewed{}}
\expandafter\def\csname GW250319_062536_CWBMEETSFARTHRESH\endcsname{\reviewed{}}
\expandafter\def\csname GW250319_125814_CWBMEETSFARTHRESH\endcsname{\reviewed{}}
\expandafter\def\csname GW250321_024326_CWBMEETSFARTHRESH\endcsname{\reviewed{\it }}
\expandafter\def\csname GW250326_015406_CWBMEETSFARTHRESH\endcsname{\reviewed{}}
\expandafter\def\csname GW250327_015331_CWBMEETSFARTHRESH\endcsname{\reviewed{}}
\expandafter\def\csname GW250328_054027_CWBMEETSFARTHRESH\endcsname{\reviewed{}}
\expandafter\def\csname GW250331_013448_CWBMEETSFARTHRESH\endcsname{\reviewed{}}
\expandafter\def\csname GW250619_203353_CWBMEETSFARTHRESH\endcsname{\reviewed{}}
\expandafter\def\csname GW250628_182319_CWBMEETSFARTHRESH\endcsname{\reviewed{\it }}
\expandafter\def\csname GW250629_055036_CWBMEETSFARTHRESH\endcsname{\reviewed{}}
\expandafter\def\csname GW250629_121304_CWBMEETSFARTHRESH\endcsname{\reviewed{}}
\expandafter\def\csname GW250701_203440_CWBMEETSFARTHRESH\endcsname{\reviewed{}}
\expandafter\def\csname GW250701_231746_CWBMEETSFARTHRESH\endcsname{\reviewed{}}
\expandafter\def\csname GW250702_133200_CWBMEETSFARTHRESH\endcsname{\reviewed{\it }}
\expandafter\def\csname GW250704_043048_CWBMEETSFARTHRESH\endcsname{\reviewed{\it }}
\expandafter\def\csname GW250704_132820_CWBMEETSFARTHRESH\endcsname{\reviewed{\it }}
\expandafter\def\csname GW250705_162956_CWBMEETSFARTHRESH\endcsname{\reviewed{}}
\expandafter\def\csname GW250711_032725_CWBMEETSFARTHRESH\endcsname{\reviewed{\it }}
\expandafter\def\csname GW250711_064646_CWBMEETSFARTHRESH\endcsname{\reviewed{\it }}
\expandafter\def\csname GW250712_142532_CWBMEETSFARTHRESH\endcsname{\reviewed{}}
\expandafter\def\csname GW250717_090104_CWBMEETSFARTHRESH\endcsname{\reviewed{\it }}
\expandafter\def\csname GW250725_040944_CWBMEETSFARTHRESH\endcsname{\reviewed{}}
\expandafter\def\csname GW250725_042050_CWBMEETSFARTHRESH\endcsname{\reviewed{}}
\expandafter\def\csname GW250726_082815_CWBMEETSFARTHRESH\endcsname{\reviewed{}}
\expandafter\def\csname GW250727_180329_CWBMEETSFARTHRESH\endcsname{\reviewed{}}
\expandafter\def\csname GW250727_200148_CWBMEETSFARTHRESH\endcsname{\reviewed{}}
\expandafter\def\csname GW250727_220426_CWBMEETSFARTHRESH\endcsname{\reviewed{\it }}
\expandafter\def\csname GW250802_202512_CWBMEETSFARTHRESH\endcsname{\reviewed{\it }}
\expandafter\def\csname GW250802_223937_CWBMEETSFARTHRESH\endcsname{\reviewed{}}
\expandafter\def\csname GW250804_005531_CWBMEETSFARTHRESH\endcsname{\reviewed{}}
\expandafter\def\csname GW250805_134908_CWBMEETSFARTHRESH\endcsname{\reviewed{}}
\expandafter\def\csname GW250806_074831_CWBMEETSFARTHRESH\endcsname{\reviewed{}}
\expandafter\def\csname GW250810_024336_CWBMEETSFARTHRESH\endcsname{\reviewed{}}
\expandafter\def\csname GW250810_091103_CWBMEETSFARTHRESH\endcsname{\reviewed{}}
\expandafter\def\csname GW250810_142357_CWBMEETSFARTHRESH\endcsname{\reviewed{}}
\expandafter\def\csname GW250813_021200_CWBMEETSFARTHRESH\endcsname{\reviewed{}}
\expandafter\def\csname GW250815_155141_CWBMEETSFARTHRESH\endcsname{\reviewed{\it }}
\expandafter\def\csname GW250816_090243_CWBMEETSFARTHRESH\endcsname{\reviewed{}}
\expandafter\def\csname GW250818_020858_CWBMEETSFARTHRESH\endcsname{\reviewed{}}
\expandafter\def\csname GW250827_012757_CWBMEETSFARTHRESH\endcsname{\reviewed{}}
\expandafter\def\csname GW250827_224940_CWBMEETSFARTHRESH\endcsname{\reviewed{}}
\expandafter\def\csname GW250830_032709_CWBMEETSFARTHRESH\endcsname{\reviewed{}}
\expandafter\def\csname GW250830_102418_CWBMEETSFARTHRESH\endcsname{\reviewed{}}
\expandafter\def\csname GW250901_185941_CWBMEETSFARTHRESH\endcsname{\reviewed{\it }}
\expandafter\def\csname GW250903_191818_CWBMEETSFARTHRESH\endcsname{\reviewed{}}
\expandafter\def\csname GW250904_033307_CWBMEETSFARTHRESH\endcsname{\reviewed{}}
\expandafter\def\csname GW250904_102208_CWBMEETSFARTHRESH\endcsname{\reviewed{}}
\expandafter\def\csname GW250904_134952_CWBMEETSFARTHRESH\endcsname{\reviewed{}}
\expandafter\def\csname GW250906_122359_CWBMEETSFARTHRESH\endcsname{\reviewed{\it }}
\expandafter\def\csname GW250908_143428_CWBMEETSFARTHRESH\endcsname{\reviewed{}}
\expandafter\def\csname GW250911_074639_CWBMEETSFARTHRESH\endcsname{\reviewed{}}
\expandafter\def\csname GW250912_064008_CWBMEETSFARTHRESH\endcsname{\reviewed{}}
\expandafter\def\csname GW250912_200417_CWBMEETSFARTHRESH\endcsname{\reviewed{}}
\expandafter\def\csname GW250917_132154_CWBMEETSFARTHRESH\endcsname{\reviewed{}}
\expandafter\def\csname GW250926_021111_CWBMEETSFARTHRESH\endcsname{\reviewed{}}
\expandafter\def\csname GW250927_152448_CWBMEETSFARTHRESH\endcsname{\reviewed{\it }}
\expandafter\def\csname GW250927_173041_CWBMEETSFARTHRESH\endcsname{\reviewed{}}
\expandafter\def\csname GW250929_002732_CWBMEETSFARTHRESH\endcsname{\reviewed{}}
\expandafter\def\csname GW250929_024108_CWBMEETSFARTHRESH\endcsname{\reviewed{\it }}
\expandafter\def\csname GW251006_233717_CWBMEETSFARTHRESH\endcsname{\reviewed{\it }}
\expandafter\def\csname GW251007_073016_CWBMEETSFARTHRESH\endcsname{\reviewed{}}
\expandafter\def\csname GW251013_024414_CWBMEETSFARTHRESH\endcsname{\reviewed{}}
\expandafter\def\csname GW251014_113323_CWBMEETSFARTHRESH\endcsname{\reviewed{}}
\expandafter\def\csname GW251016_125505_CWBMEETSFARTHRESH\endcsname{\reviewed{}}
\expandafter\def\csname GW251018_152547_CWBMEETSFARTHRESH\endcsname{\reviewed{}}
\expandafter\def\csname GW251021_032215_CWBMEETSFARTHRESH\endcsname{\reviewed{}}
\expandafter\def\csname GW251026_211605_CWBMEETSFARTHRESH\endcsname{\reviewed{}}
\expandafter\def\csname GW251031_185915_CWBMEETSFARTHRESH\endcsname{\reviewed{}}
\expandafter\def\csname GW251103_220526_CWBMEETSFARTHRESH\endcsname{\reviewed{}}
\expandafter\def\csname GW251105_125919_CWBMEETSFARTHRESH\endcsname{\reviewed{}}
\expandafter\def\csname GW251108_103243_CWBMEETSFARTHRESH\endcsname{\reviewed{}}
\expandafter\def\csname GW251108_173726_CWBMEETSFARTHRESH\endcsname{\reviewed{\it }}
\expandafter\def\csname GW251108_191328_CWBMEETSFARTHRESH\endcsname{\reviewed{}}
\expandafter\def\csname GW251110_054357_CWBMEETSFARTHRESH\endcsname{\reviewed{\it }}
\expandafter\def\csname GW251116_232221_CWBMEETSFARTHRESH\endcsname{\reviewed{}}
\expandafter\def\csname GW251117_213833_CWBMEETSFARTHRESH\endcsname{\reviewed{}}
\newcommand{\CWBMEETSFARTHRESH}[1]{\csname #1_CWBMEETSFARTHRESH\endcsname}

\expandafter\def\csname GW250129_035022_GSTLALFAR\endcsname{\reviewed{\ensuremath{11}}}
\expandafter\def\csname GW250129_170803_GSTLALFAR\endcsname{\reviewed{\ensuremath{11}}}
\expandafter\def\csname GW250131_031041_GSTLALFAR\endcsname{\reviewed{\ensuremath{28}}}
\expandafter\def\csname GW250202_184902_GSTLALFAR\endcsname{\reviewed{\ensuremath{0.39}}}
\expandafter\def\csname GW250204_052240_GSTLALFAR\endcsname{\reviewed{\ensuremath{1.4}}}
\expandafter\def\csname GW250204_055259_GSTLALFAR\endcsname{\reviewed{\ensuremath{< \ensuremath{1.0 \times 10^{-5}}}}}
\expandafter\def\csname GW250205_103541_GSTLALFAR\endcsname{\reviewed{\ensuremath{< \ensuremath{1.0 \times 10^{-5}}}}}
\expandafter\def\csname GW250205_215215_GSTLALFAR\endcsname{\reviewed{\ensuremath{0.042}}}
\expandafter\def\csname GW250206_212530_GSTLALFAR\endcsname{\reviewed{\ensuremath{5.3}}}
\expandafter\def\csname GW250207_115645_GSTLALFAR\endcsname{\reviewed{\ensuremath{< \ensuremath{1.0 \times 10^{-5}}}}}
\expandafter\def\csname GW250207_160944_GSTLALFAR\endcsname{\reviewed{\ensuremath{9.7}}}
\expandafter\def\csname GW250208_035106_GSTLALFAR\endcsname{\reviewed{\ensuremath{3.6 \times 10^{-4}}}}
\expandafter\def\csname GW250208_112702_GSTLALFAR\endcsname{\reviewed{\ensuremath{11}}}
\expandafter\def\csname GW250209_211438_GSTLALFAR\endcsname{\reviewed{\ensuremath{58}}}
\expandafter\def\csname GW250210_123213_GSTLALFAR\endcsname{\reviewed{\ensuremath{0.94}}}
\expandafter\def\csname GW250211_022546_GSTLALFAR\endcsname{\reviewed{\ensuremath{< \ensuremath{1.0 \times 10^{-5}}}}}
\expandafter\def\csname GW250211_043543_GSTLALFAR\endcsname{\reviewed{\ensuremath{0.22}}}
\expandafter\def\csname GW250213_151127_GSTLALFAR\endcsname{\reviewed{\ensuremath{8.0 \times 10^{-4}}}}
\expandafter\def\csname GW250226_224838_GSTLALFAR\endcsname{\reviewed{\ensuremath{< \ensuremath{1.0 \times 10^{-5}}}}}
\expandafter\def\csname GW250227_001245_GSTLALFAR\endcsname{\reviewed{\ensuremath{4.1 \times 10^{-5}}}}
\expandafter\def\csname GW250228_013839_GSTLALFAR\endcsname{\reviewed{\ensuremath{10}}}
\expandafter\def\csname GW250304_014131_GSTLALFAR\endcsname{\reviewed{\ensuremath{52}}}
\expandafter\def\csname GW250304_062245_GSTLALFAR\endcsname{\reviewed{\ensuremath{2.5}}}
\expandafter\def\csname GW250313_022623_GSTLALFAR\endcsname{\reviewed{\ensuremath{6.6}}}
\expandafter\def\csname GW250315_015805_GSTLALFAR\endcsname{\reviewed{\ensuremath{10}}}
\expandafter\def\csname GW250319_062536_GSTLALFAR\endcsname{\reviewed{\ensuremath{0.0045}}}
\expandafter\def\csname GW250319_125814_GSTLALFAR\endcsname{\reviewed{\ensuremath{32}}}
\expandafter\def\csname GW250321_024326_GSTLALFAR\endcsname{\reviewed{\ensuremath{4.8}}}
\expandafter\def\csname GW250326_015406_GSTLALFAR\endcsname{\reviewed{\ensuremath{1.4 \times 10^{-5}}}}
\expandafter\def\csname GW250327_015331_GSTLALFAR\endcsname{\reviewed{\ensuremath{4.9}}}
\expandafter\def\csname GW250328_054027_GSTLALFAR\endcsname{\reviewed{\ensuremath{< \ensuremath{1.0 \times 10^{-5}}}}}
\expandafter\def\csname GW250331_013448_GSTLALFAR\endcsname{\reviewed{\ensuremath{< \ensuremath{1.0 \times 10^{-5}}}}}
\expandafter\def\csname GW250619_203353_GSTLALFAR\endcsname{\reviewed{\ensuremath{7.1}}}
\expandafter\def\csname GW250628_182319_GSTLALFAR\endcsname{\reviewed{\ensuremath{< \ensuremath{1.0 \times 10^{-5}}}}}
\expandafter\def\csname GW250629_055036_GSTLALFAR\endcsname{\reviewed{\ensuremath{0.0024}}}
\expandafter\def\csname GW250629_121304_GSTLALFAR\endcsname{\reviewed{\ensuremath{0.13}}}
\expandafter\def\csname GW250701_203440_GSTLALFAR\endcsname{\reviewed{\ensuremath{< \ensuremath{1.0 \times 10^{-5}}}}}
\expandafter\def\csname GW250701_231746_GSTLALFAR\endcsname{\reviewed{\ensuremath{< \ensuremath{1.0 \times 10^{-5}}}}}
\expandafter\def\csname GW250702_133200_GSTLALFAR\endcsname{\reviewed{\ensuremath{0.20}}}
\expandafter\def\csname GW250704_043048_GSTLALFAR\endcsname{\reviewed{\ensuremath{< \ensuremath{1.0 \times 10^{-5}}}}}
\expandafter\def\csname GW250704_132820_GSTLALFAR\endcsname{\reviewed{\ensuremath{37}}}
\expandafter\def\csname GW250705_162956_GSTLALFAR\endcsname{\reviewed{\ensuremath{0.036}}}
\expandafter\def\csname GW250711_032725_GSTLALFAR\endcsname{\reviewed{\ensuremath{0.023}}}
\expandafter\def\csname GW250711_064646_GSTLALFAR\endcsname{\reviewed{\text{--}}}
\expandafter\def\csname GW250712_142532_GSTLALFAR\endcsname{\reviewed{\ensuremath{0.0029}}}
\expandafter\def\csname GW250717_090104_GSTLALFAR\endcsname{\reviewed{\ensuremath{8.4}}}
\expandafter\def\csname GW250725_040944_GSTLALFAR\endcsname{\reviewed{\ensuremath{6.9 \times 10^{-4}}}}
\expandafter\def\csname GW250725_042050_GSTLALFAR\endcsname{\reviewed{\ensuremath{8.0 \times 10^{-4}}}}
\expandafter\def\csname GW250726_082815_GSTLALFAR\endcsname{\reviewed{\ensuremath{< \ensuremath{1.0 \times 10^{-5}}}}}
\expandafter\def\csname GW250727_180329_GSTLALFAR\endcsname{\reviewed{\ensuremath{< \ensuremath{1.0 \times 10^{-5}}}}}
\expandafter\def\csname GW250727_200148_GSTLALFAR\endcsname{\reviewed{\ensuremath{< \ensuremath{1.0 \times 10^{-5}}}}}
\expandafter\def\csname GW250727_220426_GSTLALFAR\endcsname{\reviewed{\ensuremath{270}}}
\expandafter\def\csname GW250802_202512_GSTLALFAR\endcsname{\reviewed{\ensuremath{26}}}
\expandafter\def\csname GW250802_223937_GSTLALFAR\endcsname{\reviewed{\ensuremath{6.1}}}
\expandafter\def\csname GW250804_005531_GSTLALFAR\endcsname{\reviewed{\text{--}}}
\expandafter\def\csname GW250805_134908_GSTLALFAR\endcsname{\reviewed{\text{--}}}
\expandafter\def\csname GW250806_074831_GSTLALFAR\endcsname{\reviewed{\ensuremath{8.2}}}
\expandafter\def\csname GW250810_024336_GSTLALFAR\endcsname{\reviewed{\ensuremath{8.5}}}
\expandafter\def\csname GW250810_091103_GSTLALFAR\endcsname{\reviewed{\text{--}}}
\expandafter\def\csname GW250810_142357_GSTLALFAR\endcsname{\reviewed{\ensuremath{< \ensuremath{1.0 \times 10^{-5}}}}}
\expandafter\def\csname GW250813_021200_GSTLALFAR\endcsname{\reviewed{\ensuremath{< \ensuremath{1.0 \times 10^{-5}}}}}
\expandafter\def\csname GW250815_155141_GSTLALFAR\endcsname{\reviewed{\ensuremath{22}}}
\expandafter\def\csname GW250816_090243_GSTLALFAR\endcsname{\reviewed{\text{--}}}
\expandafter\def\csname GW250818_020858_GSTLALFAR\endcsname{\reviewed{\ensuremath{2.5 \times 10^{-4}}}}
\expandafter\def\csname GW250827_012757_GSTLALFAR\endcsname{\reviewed{\ensuremath{< \ensuremath{1.0 \times 10^{-5}}}}}
\expandafter\def\csname GW250827_224940_GSTLALFAR\endcsname{\reviewed{\ensuremath{< \ensuremath{1.0 \times 10^{-5}}}}}
\expandafter\def\csname GW250830_032709_GSTLALFAR\endcsname{\reviewed{\ensuremath{1.7 \times 10^{-5}}}}
\expandafter\def\csname GW250830_102418_GSTLALFAR\endcsname{\reviewed{\ensuremath{< \ensuremath{1.0 \times 10^{-5}}}}}
\expandafter\def\csname GW250901_185941_GSTLALFAR\endcsname{\reviewed{\ensuremath{< \ensuremath{1.0 \times 10^{-5}}}}}
\expandafter\def\csname GW250903_191818_GSTLALFAR\endcsname{\reviewed{\ensuremath{350}}}
\expandafter\def\csname GW250904_033307_GSTLALFAR\endcsname{\reviewed{\ensuremath{< \ensuremath{1.0 \times 10^{-5}}}}}
\expandafter\def\csname GW250904_102208_GSTLALFAR\endcsname{\reviewed{\ensuremath{< \ensuremath{1.0 \times 10^{-5}}}}}
\expandafter\def\csname GW250904_134952_GSTLALFAR\endcsname{\reviewed{\ensuremath{< \ensuremath{1.0 \times 10^{-5}}}}}
\expandafter\def\csname GW250906_122359_GSTLALFAR\endcsname{\reviewed{\ensuremath{< \ensuremath{1.0 \times 10^{-5}}}}}
\expandafter\def\csname GW250908_143428_GSTLALFAR\endcsname{\reviewed{\ensuremath{0.023}}}
\expandafter\def\csname GW250911_074639_GSTLALFAR\endcsname{\reviewed{\ensuremath{< \ensuremath{1.0 \times 10^{-5}}}}}
\expandafter\def\csname GW250912_064008_GSTLALFAR\endcsname{\reviewed{\ensuremath{< \ensuremath{1.0 \times 10^{-5}}}}}
\expandafter\def\csname GW250912_200417_GSTLALFAR\endcsname{\reviewed{\ensuremath{4.7}}}
\expandafter\def\csname GW250917_132154_GSTLALFAR\endcsname{\reviewed{\ensuremath{< \ensuremath{1.0 \times 10^{-5}}}}}
\expandafter\def\csname GW250926_021111_GSTLALFAR\endcsname{\reviewed{\ensuremath{2.9}}}
\expandafter\def\csname GW250927_152448_GSTLALFAR\endcsname{\reviewed{\ensuremath{0.94}}}
\expandafter\def\csname GW250927_173041_GSTLALFAR\endcsname{\reviewed{\ensuremath{0.23}}}
\expandafter\def\csname GW250929_002732_GSTLALFAR\endcsname{\reviewed{\ensuremath{0.47}}}
\expandafter\def\csname GW250929_024108_GSTLALFAR\endcsname{\reviewed{\ensuremath{7.2}}}
\expandafter\def\csname GW251006_233717_GSTLALFAR\endcsname{\reviewed{\text{--}}}
\expandafter\def\csname GW251007_073016_GSTLALFAR\endcsname{\reviewed{\text{--}}}
\expandafter\def\csname GW251013_024414_GSTLALFAR\endcsname{\reviewed{\ensuremath{0.0028}}}
\expandafter\def\csname GW251014_113323_GSTLALFAR\endcsname{\reviewed{\ensuremath{< \ensuremath{1.0 \times 10^{-5}}}}}
\expandafter\def\csname GW251016_125505_GSTLALFAR\endcsname{\reviewed{\ensuremath{4.3}}}
\expandafter\def\csname GW251018_152547_GSTLALFAR\endcsname{\reviewed{\ensuremath{< \ensuremath{1.0 \times 10^{-5}}}}}
\expandafter\def\csname GW251021_032215_GSTLALFAR\endcsname{\reviewed{\ensuremath{1.2 \times 10^{-5}}}}
\expandafter\def\csname GW251026_211605_GSTLALFAR\endcsname{\reviewed{\ensuremath{< \ensuremath{1.0 \times 10^{-5}}}}}
\expandafter\def\csname GW251031_185915_GSTLALFAR\endcsname{\reviewed{\ensuremath{2.5 \times 10^{-4}}}}
\expandafter\def\csname GW251103_220526_GSTLALFAR\endcsname{\reviewed{\ensuremath{< \ensuremath{1.0 \times 10^{-5}}}}}
\expandafter\def\csname GW251105_125919_GSTLALFAR\endcsname{\reviewed{\ensuremath{< \ensuremath{1.0 \times 10^{-5}}}}}
\expandafter\def\csname GW251108_103243_GSTLALFAR\endcsname{\reviewed{\ensuremath{< \ensuremath{1.0 \times 10^{-5}}}}}
\expandafter\def\csname GW251108_173726_GSTLALFAR\endcsname{\reviewed{\ensuremath{130}}}
\expandafter\def\csname GW251108_191328_GSTLALFAR\endcsname{\reviewed{\ensuremath{1.7 \times 10^{-5}}}}
\expandafter\def\csname GW251110_054357_GSTLALFAR\endcsname{\reviewed{\ensuremath{2.0}}}
\expandafter\def\csname GW251116_232221_GSTLALFAR\endcsname{\reviewed{\ensuremath{< \ensuremath{1.0 \times 10^{-5}}}}}
\expandafter\def\csname GW251117_213833_GSTLALFAR\endcsname{\reviewed{\ensuremath{< \ensuremath{1.0 \times 10^{-5}}}}}
\newcommand{\GSTLALFAR}[1]{\csname #1_GSTLALFAR\endcsname}

\expandafter\def\csname GW250129_035022_GSTLALIFAR\endcsname{\reviewed{\ensuremath{0.094}}}
\expandafter\def\csname GW250129_170803_GSTLALIFAR\endcsname{\reviewed{\ensuremath{0.094}}}
\expandafter\def\csname GW250131_031041_GSTLALIFAR\endcsname{\reviewed{\ensuremath{0.035}}}
\expandafter\def\csname GW250202_184902_GSTLALIFAR\endcsname{\reviewed{\ensuremath{2.6}}}
\expandafter\def\csname GW250204_052240_GSTLALIFAR\endcsname{\reviewed{\ensuremath{0.70}}}
\expandafter\def\csname GW250204_055259_GSTLALIFAR\endcsname{\reviewed{\ensuremath{1.0 \times 10^{5}}}}
\expandafter\def\csname GW250205_103541_GSTLALIFAR\endcsname{\reviewed{\ensuremath{1.0 \times 10^{5}}}}
\expandafter\def\csname GW250205_215215_GSTLALIFAR\endcsname{\reviewed{\ensuremath{24}}}
\expandafter\def\csname GW250206_212530_GSTLALIFAR\endcsname{\reviewed{\ensuremath{0.19}}}
\expandafter\def\csname GW250207_115645_GSTLALIFAR\endcsname{\reviewed{\ensuremath{1.0 \times 10^{5}}}}
\expandafter\def\csname GW250207_160944_GSTLALIFAR\endcsname{\reviewed{\ensuremath{0.10}}}
\expandafter\def\csname GW250208_035106_GSTLALIFAR\endcsname{\reviewed{\ensuremath{2.8 \times 10^{3}}}}
\expandafter\def\csname GW250208_112702_GSTLALIFAR\endcsname{\reviewed{\ensuremath{0.092}}}
\expandafter\def\csname GW250209_211438_GSTLALIFAR\endcsname{\reviewed{\ensuremath{0.017}}}
\expandafter\def\csname GW250210_123213_GSTLALIFAR\endcsname{\reviewed{\ensuremath{1.1}}}
\expandafter\def\csname GW250211_022546_GSTLALIFAR\endcsname{\reviewed{\ensuremath{1.0 \times 10^{5}}}}
\expandafter\def\csname GW250211_043543_GSTLALIFAR\endcsname{\reviewed{\ensuremath{4.5}}}
\expandafter\def\csname GW250213_151127_GSTLALIFAR\endcsname{\reviewed{\ensuremath{1.3 \times 10^{3}}}}
\expandafter\def\csname GW250226_224838_GSTLALIFAR\endcsname{\reviewed{\ensuremath{1.0 \times 10^{5}}}}
\expandafter\def\csname GW250227_001245_GSTLALIFAR\endcsname{\reviewed{\ensuremath{2.4 \times 10^{4}}}}
\expandafter\def\csname GW250228_013839_GSTLALIFAR\endcsname{\reviewed{\ensuremath{0.096}}}
\expandafter\def\csname GW250304_014131_GSTLALIFAR\endcsname{\reviewed{\ensuremath{0.019}}}
\expandafter\def\csname GW250304_062245_GSTLALIFAR\endcsname{\reviewed{\ensuremath{0.40}}}
\expandafter\def\csname GW250313_022623_GSTLALIFAR\endcsname{\reviewed{\ensuremath{0.15}}}
\expandafter\def\csname GW250315_015805_GSTLALIFAR\endcsname{\reviewed{\ensuremath{0.097}}}
\expandafter\def\csname GW250319_062536_GSTLALIFAR\endcsname{\reviewed{\ensuremath{220}}}
\expandafter\def\csname GW250319_125814_GSTLALIFAR\endcsname{\reviewed{\ensuremath{0.032}}}
\expandafter\def\csname GW250321_024326_GSTLALIFAR\endcsname{\reviewed{\ensuremath{0.21}}}
\expandafter\def\csname GW250326_015406_GSTLALIFAR\endcsname{\reviewed{\ensuremath{7.3 \times 10^{4}}}}
\expandafter\def\csname GW250327_015331_GSTLALIFAR\endcsname{\reviewed{\ensuremath{0.20}}}
\expandafter\def\csname GW250328_054027_GSTLALIFAR\endcsname{\reviewed{\ensuremath{1.0 \times 10^{5}}}}
\expandafter\def\csname GW250331_013448_GSTLALIFAR\endcsname{\reviewed{\ensuremath{1.0 \times 10^{5}}}}
\expandafter\def\csname GW250619_203353_GSTLALIFAR\endcsname{\reviewed{\ensuremath{0.14}}}
\expandafter\def\csname GW250628_182319_GSTLALIFAR\endcsname{\reviewed{\ensuremath{1.0 \times 10^{5}}}}
\expandafter\def\csname GW250629_055036_GSTLALIFAR\endcsname{\reviewed{\ensuremath{410}}}
\expandafter\def\csname GW250629_121304_GSTLALIFAR\endcsname{\reviewed{\ensuremath{7.5}}}
\expandafter\def\csname GW250701_203440_GSTLALIFAR\endcsname{\reviewed{\ensuremath{1.0 \times 10^{5}}}}
\expandafter\def\csname GW250701_231746_GSTLALIFAR\endcsname{\reviewed{\ensuremath{1.0 \times 10^{5}}}}
\expandafter\def\csname GW250702_133200_GSTLALIFAR\endcsname{\reviewed{\ensuremath{4.9}}}
\expandafter\def\csname GW250704_043048_GSTLALIFAR\endcsname{\reviewed{\ensuremath{1.0 \times 10^{5}}}}
\expandafter\def\csname GW250704_132820_GSTLALIFAR\endcsname{\reviewed{\ensuremath{0.027}}}
\expandafter\def\csname GW250705_162956_GSTLALIFAR\endcsname{\reviewed{\ensuremath{28}}}
\expandafter\def\csname GW250711_032725_GSTLALIFAR\endcsname{\reviewed{\ensuremath{43}}}
\expandafter\def\csname GW250711_064646_GSTLALIFAR\endcsname{\reviewed{\text{--}}}
\expandafter\def\csname GW250712_142532_GSTLALIFAR\endcsname{\reviewed{\ensuremath{350}}}
\expandafter\def\csname GW250717_090104_GSTLALIFAR\endcsname{\reviewed{\ensuremath{0.12}}}
\expandafter\def\csname GW250725_040944_GSTLALIFAR\endcsname{\reviewed{\ensuremath{1.5 \times 10^{3}}}}
\expandafter\def\csname GW250725_042050_GSTLALIFAR\endcsname{\reviewed{\ensuremath{1.3 \times 10^{3}}}}
\expandafter\def\csname GW250726_082815_GSTLALIFAR\endcsname{\reviewed{\ensuremath{1.0 \times 10^{5}}}}
\expandafter\def\csname GW250727_180329_GSTLALIFAR\endcsname{\reviewed{\ensuremath{1.0 \times 10^{5}}}}
\expandafter\def\csname GW250727_200148_GSTLALIFAR\endcsname{\reviewed{\ensuremath{1.0 \times 10^{5}}}}
\expandafter\def\csname GW250727_220426_GSTLALIFAR\endcsname{\reviewed{\ensuremath{0.0037}}}
\expandafter\def\csname GW250802_202512_GSTLALIFAR\endcsname{\reviewed{\ensuremath{0.039}}}
\expandafter\def\csname GW250802_223937_GSTLALIFAR\endcsname{\reviewed{\ensuremath{0.16}}}
\expandafter\def\csname GW250804_005531_GSTLALIFAR\endcsname{\reviewed{\text{--}}}
\expandafter\def\csname GW250805_134908_GSTLALIFAR\endcsname{\reviewed{\text{--}}}
\expandafter\def\csname GW250806_074831_GSTLALIFAR\endcsname{\reviewed{\ensuremath{0.12}}}
\expandafter\def\csname GW250810_024336_GSTLALIFAR\endcsname{\reviewed{\ensuremath{0.12}}}
\expandafter\def\csname GW250810_091103_GSTLALIFAR\endcsname{\reviewed{\text{--}}}
\expandafter\def\csname GW250810_142357_GSTLALIFAR\endcsname{\reviewed{\ensuremath{1.0 \times 10^{5}}}}
\expandafter\def\csname GW250813_021200_GSTLALIFAR\endcsname{\reviewed{\ensuremath{1.0 \times 10^{5}}}}
\expandafter\def\csname GW250815_155141_GSTLALIFAR\endcsname{\reviewed{\ensuremath{0.046}}}
\expandafter\def\csname GW250816_090243_GSTLALIFAR\endcsname{\reviewed{\text{--}}}
\expandafter\def\csname GW250818_020858_GSTLALIFAR\endcsname{\reviewed{\ensuremath{4.0 \times 10^{3}}}}
\expandafter\def\csname GW250827_012757_GSTLALIFAR\endcsname{\reviewed{\ensuremath{1.0 \times 10^{5}}}}
\expandafter\def\csname GW250827_224940_GSTLALIFAR\endcsname{\reviewed{\ensuremath{1.0 \times 10^{5}}}}
\expandafter\def\csname GW250830_032709_GSTLALIFAR\endcsname{\reviewed{\ensuremath{6.0 \times 10^{4}}}}
\expandafter\def\csname GW250830_102418_GSTLALIFAR\endcsname{\reviewed{\ensuremath{1.0 \times 10^{5}}}}
\expandafter\def\csname GW250901_185941_GSTLALIFAR\endcsname{\reviewed{\ensuremath{1.0 \times 10^{5}}}}
\expandafter\def\csname GW250903_191818_GSTLALIFAR\endcsname{\reviewed{\ensuremath{0.0028}}}
\expandafter\def\csname GW250904_033307_GSTLALIFAR\endcsname{\reviewed{\ensuremath{1.0 \times 10^{5}}}}
\expandafter\def\csname GW250904_102208_GSTLALIFAR\endcsname{\reviewed{\ensuremath{1.0 \times 10^{5}}}}
\expandafter\def\csname GW250904_134952_GSTLALIFAR\endcsname{\reviewed{\ensuremath{1.0 \times 10^{5}}}}
\expandafter\def\csname GW250906_122359_GSTLALIFAR\endcsname{\reviewed{\ensuremath{1.0 \times 10^{5}}}}
\expandafter\def\csname GW250908_143428_GSTLALIFAR\endcsname{\reviewed{\ensuremath{43}}}
\expandafter\def\csname GW250911_074639_GSTLALIFAR\endcsname{\reviewed{\ensuremath{1.0 \times 10^{5}}}}
\expandafter\def\csname GW250912_064008_GSTLALIFAR\endcsname{\reviewed{\ensuremath{1.0 \times 10^{5}}}}
\expandafter\def\csname GW250912_200417_GSTLALIFAR\endcsname{\reviewed{\ensuremath{0.21}}}
\expandafter\def\csname GW250917_132154_GSTLALIFAR\endcsname{\reviewed{\ensuremath{1.0 \times 10^{5}}}}
\expandafter\def\csname GW250926_021111_GSTLALIFAR\endcsname{\reviewed{\ensuremath{0.35}}}
\expandafter\def\csname GW250927_152448_GSTLALIFAR\endcsname{\reviewed{\ensuremath{1.1}}}
\expandafter\def\csname GW250927_173041_GSTLALIFAR\endcsname{\reviewed{\ensuremath{4.4}}}
\expandafter\def\csname GW250929_002732_GSTLALIFAR\endcsname{\reviewed{\ensuremath{2.1}}}
\expandafter\def\csname GW250929_024108_GSTLALIFAR\endcsname{\reviewed{\ensuremath{0.14}}}
\expandafter\def\csname GW251006_233717_GSTLALIFAR\endcsname{\reviewed{\text{--}}}
\expandafter\def\csname GW251007_073016_GSTLALIFAR\endcsname{\reviewed{\text{--}}}
\expandafter\def\csname GW251013_024414_GSTLALIFAR\endcsname{\reviewed{\ensuremath{350}}}
\expandafter\def\csname GW251014_113323_GSTLALIFAR\endcsname{\reviewed{\ensuremath{1.0 \times 10^{5}}}}
\expandafter\def\csname GW251016_125505_GSTLALIFAR\endcsname{\reviewed{\ensuremath{0.23}}}
\expandafter\def\csname GW251018_152547_GSTLALIFAR\endcsname{\reviewed{\ensuremath{1.0 \times 10^{5}}}}
\expandafter\def\csname GW251021_032215_GSTLALIFAR\endcsname{\reviewed{\ensuremath{8.6 \times 10^{4}}}}
\expandafter\def\csname GW251026_211605_GSTLALIFAR\endcsname{\reviewed{\ensuremath{1.0 \times 10^{5}}}}
\expandafter\def\csname GW251031_185915_GSTLALIFAR\endcsname{\reviewed{\ensuremath{4.1 \times 10^{3}}}}
\expandafter\def\csname GW251103_220526_GSTLALIFAR\endcsname{\reviewed{\ensuremath{1.0 \times 10^{5}}}}
\expandafter\def\csname GW251105_125919_GSTLALIFAR\endcsname{\reviewed{\ensuremath{1.0 \times 10^{5}}}}
\expandafter\def\csname GW251108_103243_GSTLALIFAR\endcsname{\reviewed{\ensuremath{1.0 \times 10^{5}}}}
\expandafter\def\csname GW251108_173726_GSTLALIFAR\endcsname{\reviewed{\ensuremath{0.0078}}}
\expandafter\def\csname GW251108_191328_GSTLALIFAR\endcsname{\reviewed{\ensuremath{5.7 \times 10^{4}}}}
\expandafter\def\csname GW251110_054357_GSTLALIFAR\endcsname{\reviewed{\ensuremath{0.50}}}
\expandafter\def\csname GW251116_232221_GSTLALIFAR\endcsname{\reviewed{\ensuremath{1.0 \times 10^{5}}}}
\expandafter\def\csname GW251117_213833_GSTLALIFAR\endcsname{\reviewed{\ensuremath{1.0 \times 10^{5}}}}

\expandafter\def\csname GW250129_035022_GSTLALSNR\endcsname{\reviewed{\ensuremath{7.3}}}
\expandafter\def\csname GW250129_170803_GSTLALSNR\endcsname{\reviewed{\ensuremath{8.8}}}
\expandafter\def\csname GW250131_031041_GSTLALSNR\endcsname{\reviewed{\ensuremath{8.2}}}
\expandafter\def\csname GW250202_184902_GSTLALSNR\endcsname{\reviewed{\ensuremath{8.0}}}
\expandafter\def\csname GW250204_052240_GSTLALSNR\endcsname{\reviewed{\ensuremath{8.4}}}
\expandafter\def\csname GW250204_055259_GSTLALSNR\endcsname{\reviewed{\ensuremath{11.4}}}
\expandafter\def\csname GW250205_103541_GSTLALSNR\endcsname{\reviewed{\ensuremath{12.8}}}
\expandafter\def\csname GW250205_215215_GSTLALSNR\endcsname{\reviewed{\ensuremath{8.8}}}
\expandafter\def\csname GW250206_212530_GSTLALSNR\endcsname{\reviewed{\ensuremath{9.7}}}
\expandafter\def\csname GW250207_115645_GSTLALSNR\endcsname{\reviewed{\ensuremath{46.9}}}
\expandafter\def\csname GW250207_160944_GSTLALSNR\endcsname{\reviewed{\ensuremath{9.1}}}
\expandafter\def\csname GW250208_035106_GSTLALSNR\endcsname{\reviewed{\ensuremath{9.6}}}
\expandafter\def\csname GW250208_112702_GSTLALSNR\endcsname{\reviewed{\ensuremath{8.9}}}
\expandafter\def\csname GW250209_211438_GSTLALSNR\endcsname{\reviewed{\ensuremath{7.8}}}
\expandafter\def\csname GW250210_123213_GSTLALSNR\endcsname{\reviewed{\ensuremath{34.4}}}
\expandafter\def\csname GW250211_022546_GSTLALSNR\endcsname{\reviewed{\ensuremath{11.6}}}
\expandafter\def\csname GW250211_043543_GSTLALSNR\endcsname{\reviewed{\ensuremath{9.1}}}
\expandafter\def\csname GW250213_151127_GSTLALSNR\endcsname{\reviewed{\ensuremath{10.8}}}
\expandafter\def\csname GW250226_224838_GSTLALSNR\endcsname{\reviewed{\ensuremath{10.3}}}
\expandafter\def\csname GW250227_001245_GSTLALSNR\endcsname{\reviewed{\ensuremath{11.1}}}
\expandafter\def\csname GW250228_013839_GSTLALSNR\endcsname{\reviewed{\ensuremath{8.6}}}
\expandafter\def\csname GW250304_014131_GSTLALSNR\endcsname{\reviewed{\ensuremath{8.7}}}
\expandafter\def\csname GW250304_062245_GSTLALSNR\endcsname{\reviewed{\ensuremath{9.1}}}
\expandafter\def\csname GW250313_022623_GSTLALSNR\endcsname{\reviewed{\ensuremath{9.0}}}
\expandafter\def\csname GW250315_015805_GSTLALSNR\endcsname{\reviewed{\ensuremath{7.6}}}
\expandafter\def\csname GW250319_062536_GSTLALSNR\endcsname{\reviewed{\ensuremath{9.1}}}
\expandafter\def\csname GW250319_125814_GSTLALSNR\endcsname{\reviewed{\ensuremath{8.3}}}
\expandafter\def\csname GW250321_024326_GSTLALSNR\endcsname{\reviewed{\ensuremath{8.6}}}
\expandafter\def\csname GW250326_015406_GSTLALSNR\endcsname{\reviewed{\ensuremath{9.8}}}
\expandafter\def\csname GW250327_015331_GSTLALSNR\endcsname{\reviewed{\ensuremath{9.0}}}
\expandafter\def\csname GW250328_054027_GSTLALSNR\endcsname{\reviewed{\ensuremath{24.9}}}
\expandafter\def\csname GW250331_013448_GSTLALSNR\endcsname{\reviewed{\ensuremath{24.2}}}
\expandafter\def\csname GW250619_203353_GSTLALSNR\endcsname{\reviewed{\ensuremath{8.1}}}
\expandafter\def\csname GW250628_182319_GSTLALSNR\endcsname{\reviewed{\ensuremath{12.5}}}
\expandafter\def\csname GW250629_055036_GSTLALSNR\endcsname{\reviewed{\ensuremath{9.5}}}
\expandafter\def\csname GW250629_121304_GSTLALSNR\endcsname{\reviewed{\ensuremath{10.2}}}
\expandafter\def\csname GW250701_203440_GSTLALSNR\endcsname{\reviewed{\ensuremath{17.1}}}
\expandafter\def\csname GW250701_231746_GSTLALSNR\endcsname{\reviewed{\ensuremath{22.4}}}
\expandafter\def\csname GW250702_133200_GSTLALSNR\endcsname{\reviewed{\ensuremath{8.8}}}
\expandafter\def\csname GW250704_043048_GSTLALSNR\endcsname{\reviewed{\ensuremath{13.6}}}
\expandafter\def\csname GW250704_132820_GSTLALSNR\endcsname{\reviewed{\ensuremath{7.6}}}
\expandafter\def\csname GW250705_162956_GSTLALSNR\endcsname{\reviewed{\ensuremath{11.0}}}
\expandafter\def\csname GW250711_032725_GSTLALSNR\endcsname{\reviewed{\ensuremath{9.3}}}
\expandafter\def\csname GW250711_064646_GSTLALSNR\endcsname{\reviewed{\text{--}}}
\expandafter\def\csname GW250712_142532_GSTLALSNR\endcsname{\reviewed{\ensuremath{11.1}}}
\expandafter\def\csname GW250717_090104_GSTLALSNR\endcsname{\reviewed{\ensuremath{8.1}}}
\expandafter\def\csname GW250725_040944_GSTLALSNR\endcsname{\reviewed{\ensuremath{11.4}}}
\expandafter\def\csname GW250725_042050_GSTLALSNR\endcsname{\reviewed{\ensuremath{9.7}}}
\expandafter\def\csname GW250726_082815_GSTLALSNR\endcsname{\reviewed{\ensuremath{12.1}}}
\expandafter\def\csname GW250727_180329_GSTLALSNR\endcsname{\reviewed{\ensuremath{15.1}}}
\expandafter\def\csname GW250727_200148_GSTLALSNR\endcsname{\reviewed{\ensuremath{12.4}}}
\expandafter\def\csname GW250727_220426_GSTLALSNR\endcsname{\reviewed{\ensuremath{9.3}}}
\expandafter\def\csname GW250802_202512_GSTLALSNR\endcsname{\reviewed{\ensuremath{8.4}}}
\expandafter\def\csname GW250802_223937_GSTLALSNR\endcsname{\reviewed{\ensuremath{7.8}}}
\expandafter\def\csname GW250804_005531_GSTLALSNR\endcsname{\reviewed{\text{--}}}
\expandafter\def\csname GW250805_134908_GSTLALSNR\endcsname{\reviewed{\text{--}}}
\expandafter\def\csname GW250806_074831_GSTLALSNR\endcsname{\reviewed{\ensuremath{9.1}}}
\expandafter\def\csname GW250810_024336_GSTLALSNR\endcsname{\reviewed{\ensuremath{8.4}}}
\expandafter\def\csname GW250810_091103_GSTLALSNR\endcsname{\reviewed{\text{--}}}
\expandafter\def\csname GW250810_142357_GSTLALSNR\endcsname{\reviewed{\ensuremath{12.7}}}
\expandafter\def\csname GW250813_021200_GSTLALSNR\endcsname{\reviewed{\ensuremath{21.4}}}
\expandafter\def\csname GW250815_155141_GSTLALSNR\endcsname{\reviewed{\ensuremath{7.8}}}
\expandafter\def\csname GW250816_090243_GSTLALSNR\endcsname{\reviewed{\text{--}}}
\expandafter\def\csname GW250818_020858_GSTLALSNR\endcsname{\reviewed{\ensuremath{11.3}}}
\expandafter\def\csname GW250827_012757_GSTLALSNR\endcsname{\reviewed{\ensuremath{12.2}}}
\expandafter\def\csname GW250827_224940_GSTLALSNR\endcsname{\reviewed{\ensuremath{11.2}}}
\expandafter\def\csname GW250830_032709_GSTLALSNR\endcsname{\reviewed{\ensuremath{10.7}}}
\expandafter\def\csname GW250830_102418_GSTLALSNR\endcsname{\reviewed{\ensuremath{18.5}}}
\expandafter\def\csname GW250901_185941_GSTLALSNR\endcsname{\reviewed{\ensuremath{10.4}}}
\expandafter\def\csname GW250903_191818_GSTLALSNR\endcsname{\reviewed{\ensuremath{8.3}}}
\expandafter\def\csname GW250904_033307_GSTLALSNR\endcsname{\reviewed{\ensuremath{10.7}}}
\expandafter\def\csname GW250904_102208_GSTLALSNR\endcsname{\reviewed{\ensuremath{13.1}}}
\expandafter\def\csname GW250904_134952_GSTLALSNR\endcsname{\reviewed{\ensuremath{11.6}}}
\expandafter\def\csname GW250906_122359_GSTLALSNR\endcsname{\reviewed{\ensuremath{12.1}}}
\expandafter\def\csname GW250908_143428_GSTLALSNR\endcsname{\reviewed{\ensuremath{10.2}}}
\expandafter\def\csname GW250911_074639_GSTLALSNR\endcsname{\reviewed{\ensuremath{11.3}}}
\expandafter\def\csname GW250912_064008_GSTLALSNR\endcsname{\reviewed{\ensuremath{11.6}}}
\expandafter\def\csname GW250912_200417_GSTLALSNR\endcsname{\reviewed{\ensuremath{9.4}}}
\expandafter\def\csname GW250917_132154_GSTLALSNR\endcsname{\reviewed{\ensuremath{13.5}}}
\expandafter\def\csname GW250926_021111_GSTLALSNR\endcsname{\reviewed{\ensuremath{8.6}}}
\expandafter\def\csname GW250927_152448_GSTLALSNR\endcsname{\reviewed{\ensuremath{9.9}}}
\expandafter\def\csname GW250927_173041_GSTLALSNR\endcsname{\reviewed{\ensuremath{9.4}}}
\expandafter\def\csname GW250929_002732_GSTLALSNR\endcsname{\reviewed{\ensuremath{8.9}}}
\expandafter\def\csname GW250929_024108_GSTLALSNR\endcsname{\reviewed{\ensuremath{8.0}}}
\expandafter\def\csname GW251006_233717_GSTLALSNR\endcsname{\reviewed{\text{--}}}
\expandafter\def\csname GW251007_073016_GSTLALSNR\endcsname{\reviewed{\text{--}}}
\expandafter\def\csname GW251013_024414_GSTLALSNR\endcsname{\reviewed{\ensuremath{11.5}}}
\expandafter\def\csname GW251014_113323_GSTLALSNR\endcsname{\reviewed{\ensuremath{22.4}}}
\expandafter\def\csname GW251016_125505_GSTLALSNR\endcsname{\reviewed{\ensuremath{7.7}}}
\expandafter\def\csname GW251018_152547_GSTLALSNR\endcsname{\reviewed{\ensuremath{12.4}}}
\expandafter\def\csname GW251021_032215_GSTLALSNR\endcsname{\reviewed{\ensuremath{10.3}}}
\expandafter\def\csname GW251026_211605_GSTLALSNR\endcsname{\reviewed{\ensuremath{11.2}}}
\expandafter\def\csname GW251031_185915_GSTLALSNR\endcsname{\reviewed{\ensuremath{13.2}}}
\expandafter\def\csname GW251103_220526_GSTLALSNR\endcsname{\reviewed{\ensuremath{11.2}}}
\expandafter\def\csname GW251105_125919_GSTLALSNR\endcsname{\reviewed{\ensuremath{12.5}}}
\expandafter\def\csname GW251108_103243_GSTLALSNR\endcsname{\reviewed{\ensuremath{12.0}}}
\expandafter\def\csname GW251108_173726_GSTLALSNR\endcsname{\reviewed{\ensuremath{8.1}}}
\expandafter\def\csname GW251108_191328_GSTLALSNR\endcsname{\reviewed{\ensuremath{10.5}}}
\expandafter\def\csname GW251110_054357_GSTLALSNR\endcsname{\reviewed{\ensuremath{8.6}}}
\expandafter\def\csname GW251116_232221_GSTLALSNR\endcsname{\reviewed{\ensuremath{18.7}}}
\expandafter\def\csname GW251117_213833_GSTLALSNR\endcsname{\reviewed{\ensuremath{13.1}}}
\newcommand{\GSTLALSNR}[1]{\csname #1_GSTLALSNR\endcsname}

\expandafter\def\csname GW250129_035022_GSTLALLIVINGSTONSNR\endcsname{\reviewed{\ensuremath{5.2}}}
\expandafter\def\csname GW250129_170803_GSTLALLIVINGSTONSNR\endcsname{\reviewed{\ensuremath{5.6}}}
\expandafter\def\csname GW250131_031041_GSTLALLIVINGSTONSNR\endcsname{\reviewed{\ensuremath{6.2}}}
\expandafter\def\csname GW250202_184902_GSTLALLIVINGSTONSNR\endcsname{\reviewed{\ensuremath{5.9}}}
\expandafter\def\csname GW250204_052240_GSTLALLIVINGSTONSNR\endcsname{\reviewed{\ensuremath{6.9}}}
\expandafter\def\csname GW250204_055259_GSTLALLIVINGSTONSNR\endcsname{\reviewed{\ensuremath{8.1}}}
\expandafter\def\csname GW250205_103541_GSTLALLIVINGSTONSNR\endcsname{\reviewed{\ensuremath{9.3}}}
\expandafter\def\csname GW250205_215215_GSTLALLIVINGSTONSNR\endcsname{\reviewed{\ensuremath{5.7}}}
\expandafter\def\csname GW250206_212530_GSTLALLIVINGSTONSNR\endcsname{\reviewed{\ensuremath{8.0}}}
\expandafter\def\csname GW250207_115645_GSTLALLIVINGSTONSNR\endcsname{\reviewed{\ensuremath{46.2}}}
\expandafter\def\csname GW250207_160944_GSTLALLIVINGSTONSNR\endcsname{\reviewed{\ensuremath{4.8}}}
\expandafter\def\csname GW250208_035106_GSTLALLIVINGSTONSNR\endcsname{\reviewed{\ensuremath{6.0}}}
\expandafter\def\csname GW250208_112702_GSTLALLIVINGSTONSNR\endcsname{\reviewed{\ensuremath{7.3}}}
\expandafter\def\csname GW250209_211438_GSTLALLIVINGSTONSNR\endcsname{\reviewed{\ensuremath{4.9}}}
\expandafter\def\csname GW250210_123213_GSTLALLIVINGSTONSNR\endcsname{\reviewed{\ensuremath{4.1}}}
\expandafter\def\csname GW250211_022546_GSTLALLIVINGSTONSNR\endcsname{\reviewed{\ensuremath{9.6}}}
\expandafter\def\csname GW250211_043543_GSTLALLIVINGSTONSNR\endcsname{\reviewed{\ensuremath{7.1}}}
\expandafter\def\csname GW250213_151127_GSTLALLIVINGSTONSNR\endcsname{\reviewed{\ensuremath{7.2}}}
\expandafter\def\csname GW250226_224838_GSTLALLIVINGSTONSNR\endcsname{\reviewed{\ensuremath{6.0}}}
\expandafter\def\csname GW250227_001245_GSTLALLIVINGSTONSNR\endcsname{\reviewed{\ensuremath{10.3}}}
\expandafter\def\csname GW250228_013839_GSTLALLIVINGSTONSNR\endcsname{\reviewed{\ensuremath{6.3}}}
\expandafter\def\csname GW250304_014131_GSTLALLIVINGSTONSNR\endcsname{\reviewed{\ensuremath{5.8}}}
\expandafter\def\csname GW250304_062245_GSTLALLIVINGSTONSNR\endcsname{\reviewed{\ensuremath{7.0}}}
\expandafter\def\csname GW250313_022623_GSTLALLIVINGSTONSNR\endcsname{\reviewed{\ensuremath{5.2}}}
\expandafter\def\csname GW250315_015805_GSTLALLIVINGSTONSNR\endcsname{\reviewed{\ensuremath{4.0}}}
\expandafter\def\csname GW250319_062536_GSTLALLIVINGSTONSNR\endcsname{\reviewed{\ensuremath{5.7}}}
\expandafter\def\csname GW250319_125814_GSTLALLIVINGSTONSNR\endcsname{\reviewed{\ensuremath{5.2}}}
\expandafter\def\csname GW250321_024326_GSTLALLIVINGSTONSNR\endcsname{\reviewed{\ensuremath{6.6}}}
\expandafter\def\csname GW250326_015406_GSTLALLIVINGSTONSNR\endcsname{\reviewed{\ensuremath{7.8}}}
\expandafter\def\csname GW250327_015331_GSTLALLIVINGSTONSNR\endcsname{\reviewed{\ensuremath{6.1}}}
\expandafter\def\csname GW250328_054027_GSTLALLIVINGSTONSNR\endcsname{\reviewed{\ensuremath{17.5}}}
\expandafter\def\csname GW250331_013448_GSTLALLIVINGSTONSNR\endcsname{\reviewed{\ensuremath{7.8}}}
\expandafter\def\csname GW250619_203353_GSTLALLIVINGSTONSNR\endcsname{\reviewed{\ensuremath{7.0}}}
\expandafter\def\csname GW250628_182319_GSTLALLIVINGSTONSNR\endcsname{\reviewed{\ensuremath{8.2}}}
\expandafter\def\csname GW250629_055036_GSTLALLIVINGSTONSNR\endcsname{\reviewed{\ensuremath{7.1}}}
\expandafter\def\csname GW250629_121304_GSTLALLIVINGSTONSNR\endcsname{\reviewed{\ensuremath{8.8}}}
\expandafter\def\csname GW250701_203440_GSTLALLIVINGSTONSNR\endcsname{\reviewed{\ensuremath{17.1}}}
\expandafter\def\csname GW250701_231746_GSTLALLIVINGSTONSNR\endcsname{\reviewed{\ensuremath{22.4}}}
\expandafter\def\csname GW250702_133200_GSTLALLIVINGSTONSNR\endcsname{\reviewed{\ensuremath{6.7}}}
\expandafter\def\csname GW250704_043048_GSTLALLIVINGSTONSNR\endcsname{\reviewed{\ensuremath{9.9}}}
\expandafter\def\csname GW250704_132820_GSTLALLIVINGSTONSNR\endcsname{\reviewed{\ensuremath{5.6}}}
\expandafter\def\csname GW250705_162956_GSTLALLIVINGSTONSNR\endcsname{\reviewed{\ensuremath{5.2}}}
\expandafter\def\csname GW250711_032725_GSTLALLIVINGSTONSNR\endcsname{\reviewed{\ensuremath{6.0}}}
\expandafter\def\csname GW250711_064646_GSTLALLIVINGSTONSNR\endcsname{\reviewed{\text{--}}}
\expandafter\def\csname GW250712_142532_GSTLALLIVINGSTONSNR\endcsname{\reviewed{\ensuremath{5.0}}}
\expandafter\def\csname GW250717_090104_GSTLALLIVINGSTONSNR\endcsname{\reviewed{\ensuremath{5.3}}}
\expandafter\def\csname GW250725_040944_GSTLALLIVINGSTONSNR\endcsname{\reviewed{\ensuremath{7.2}}}
\expandafter\def\csname GW250725_042050_GSTLALLIVINGSTONSNR\endcsname{\reviewed{\ensuremath{7.3}}}
\expandafter\def\csname GW250726_082815_GSTLALLIVINGSTONSNR\endcsname{\reviewed{\ensuremath{7.8}}}
\expandafter\def\csname GW250727_180329_GSTLALLIVINGSTONSNR\endcsname{\reviewed{\ensuremath{12.0}}}
\expandafter\def\csname GW250727_200148_GSTLALLIVINGSTONSNR\endcsname{\reviewed{\ensuremath{7.1}}}
\expandafter\def\csname GW250727_220426_GSTLALLIVINGSTONSNR\endcsname{\reviewed{\ensuremath{5.2}}}
\expandafter\def\csname GW250802_202512_GSTLALLIVINGSTONSNR\endcsname{\reviewed{\ensuremath{6.0}}}
\expandafter\def\csname GW250802_223937_GSTLALLIVINGSTONSNR\endcsname{\reviewed{\ensuremath{6.1}}}
\expandafter\def\csname GW250804_005531_GSTLALLIVINGSTONSNR\endcsname{\reviewed{\text{--}}}
\expandafter\def\csname GW250805_134908_GSTLALLIVINGSTONSNR\endcsname{\reviewed{\text{--}}}
\expandafter\def\csname GW250806_074831_GSTLALLIVINGSTONSNR\endcsname{\reviewed{\text{--}}}
\expandafter\def\csname GW250810_024336_GSTLALLIVINGSTONSNR\endcsname{\reviewed{\ensuremath{5.6}}}
\expandafter\def\csname GW250810_091103_GSTLALLIVINGSTONSNR\endcsname{\reviewed{\text{--}}}
\expandafter\def\csname GW250810_142357_GSTLALLIVINGSTONSNR\endcsname{\reviewed{\text{--}}}
\expandafter\def\csname GW250813_021200_GSTLALLIVINGSTONSNR\endcsname{\reviewed{\ensuremath{12.2}}}
\expandafter\def\csname GW250815_155141_GSTLALLIVINGSTONSNR\endcsname{\reviewed{\ensuremath{5.0}}}
\expandafter\def\csname GW250816_090243_GSTLALLIVINGSTONSNR\endcsname{\reviewed{\text{--}}}
\expandafter\def\csname GW250818_020858_GSTLALLIVINGSTONSNR\endcsname{\reviewed{\ensuremath{5.3}}}
\expandafter\def\csname GW250827_012757_GSTLALLIVINGSTONSNR\endcsname{\reviewed{\ensuremath{8.5}}}
\expandafter\def\csname GW250827_224940_GSTLALLIVINGSTONSNR\endcsname{\reviewed{\ensuremath{7.5}}}
\expandafter\def\csname GW250830_032709_GSTLALLIVINGSTONSNR\endcsname{\reviewed{\ensuremath{6.2}}}
\expandafter\def\csname GW250830_102418_GSTLALLIVINGSTONSNR\endcsname{\reviewed{\ensuremath{11.1}}}
\expandafter\def\csname GW250901_185941_GSTLALLIVINGSTONSNR\endcsname{\reviewed{\ensuremath{8.4}}}
\expandafter\def\csname GW250903_191818_GSTLALLIVINGSTONSNR\endcsname{\reviewed{\ensuremath{6.3}}}
\expandafter\def\csname GW250904_033307_GSTLALLIVINGSTONSNR\endcsname{\reviewed{\ensuremath{7.2}}}
\expandafter\def\csname GW250904_102208_GSTLALLIVINGSTONSNR\endcsname{\reviewed{\ensuremath{10.2}}}
\expandafter\def\csname GW250904_134952_GSTLALLIVINGSTONSNR\endcsname{\reviewed{\ensuremath{8.3}}}
\expandafter\def\csname GW250906_122359_GSTLALLIVINGSTONSNR\endcsname{\reviewed{\ensuremath{7.3}}}
\expandafter\def\csname GW250908_143428_GSTLALLIVINGSTONSNR\endcsname{\reviewed{\text{--}}}
\expandafter\def\csname GW250911_074639_GSTLALLIVINGSTONSNR\endcsname{\reviewed{\ensuremath{8.7}}}
\expandafter\def\csname GW250912_064008_GSTLALLIVINGSTONSNR\endcsname{\reviewed{\ensuremath{9.1}}}
\expandafter\def\csname GW250912_200417_GSTLALLIVINGSTONSNR\endcsname{\reviewed{\ensuremath{8.5}}}
\expandafter\def\csname GW250917_132154_GSTLALLIVINGSTONSNR\endcsname{\reviewed{\text{--}}}
\expandafter\def\csname GW250926_021111_GSTLALLIVINGSTONSNR\endcsname{\reviewed{\ensuremath{5.8}}}
\expandafter\def\csname GW250927_152448_GSTLALLIVINGSTONSNR\endcsname{\reviewed{\ensuremath{5.4}}}
\expandafter\def\csname GW250927_173041_GSTLALLIVINGSTONSNR\endcsname{\reviewed{\ensuremath{8.0}}}
\expandafter\def\csname GW250929_002732_GSTLALLIVINGSTONSNR\endcsname{\reviewed{\ensuremath{6.7}}}
\expandafter\def\csname GW250929_024108_GSTLALLIVINGSTONSNR\endcsname{\reviewed{\ensuremath{4.1}}}
\expandafter\def\csname GW251006_233717_GSTLALLIVINGSTONSNR\endcsname{\reviewed{\text{--}}}
\expandafter\def\csname GW251007_073016_GSTLALLIVINGSTONSNR\endcsname{\reviewed{\text{--}}}
\expandafter\def\csname GW251013_024414_GSTLALLIVINGSTONSNR\endcsname{\reviewed{\ensuremath{7.4}}}
\expandafter\def\csname GW251014_113323_GSTLALLIVINGSTONSNR\endcsname{\reviewed{\ensuremath{19.4}}}
\expandafter\def\csname GW251016_125505_GSTLALLIVINGSTONSNR\endcsname{\reviewed{\ensuremath{4.9}}}
\expandafter\def\csname GW251018_152547_GSTLALLIVINGSTONSNR\endcsname{\reviewed{\ensuremath{7.5}}}
\expandafter\def\csname GW251021_032215_GSTLALLIVINGSTONSNR\endcsname{\reviewed{\ensuremath{5.8}}}
\expandafter\def\csname GW251026_211605_GSTLALLIVINGSTONSNR\endcsname{\reviewed{\ensuremath{7.1}}}
\expandafter\def\csname GW251031_185915_GSTLALLIVINGSTONSNR\endcsname{\reviewed{\ensuremath{5.8}}}
\expandafter\def\csname GW251103_220526_GSTLALLIVINGSTONSNR\endcsname{\reviewed{\ensuremath{7.7}}}
\expandafter\def\csname GW251105_125919_GSTLALLIVINGSTONSNR\endcsname{\reviewed{\ensuremath{10.0}}}
\expandafter\def\csname GW251108_103243_GSTLALLIVINGSTONSNR\endcsname{\reviewed{\ensuremath{8.3}}}
\expandafter\def\csname GW251108_173726_GSTLALLIVINGSTONSNR\endcsname{\reviewed{\ensuremath{4.1}}}
\expandafter\def\csname GW251108_191328_GSTLALLIVINGSTONSNR\endcsname{\reviewed{\ensuremath{7.1}}}
\expandafter\def\csname GW251110_054357_GSTLALLIVINGSTONSNR\endcsname{\reviewed{\ensuremath{5.7}}}
\expandafter\def\csname GW251116_232221_GSTLALLIVINGSTONSNR\endcsname{\reviewed{\ensuremath{15.0}}}
\expandafter\def\csname GW251117_213833_GSTLALLIVINGSTONSNR\endcsname{\reviewed{\ensuremath{8.9}}}
\newcommand{\GSTLALLIVINGSTONSNR}[1]{\csname #1_GSTLALLIVINGSTONSNR\endcsname}

\expandafter\def\csname GW250129_035022_GSTLALHANFORDSNR\endcsname{\reviewed{\ensuremath{5.0}}}
\expandafter\def\csname GW250129_170803_GSTLALHANFORDSNR\endcsname{\reviewed{\ensuremath{6.9}}}
\expandafter\def\csname GW250131_031041_GSTLALHANFORDSNR\endcsname{\reviewed{\ensuremath{4.8}}}
\expandafter\def\csname GW250202_184902_GSTLALHANFORDSNR\endcsname{\reviewed{\ensuremath{5.4}}}
\expandafter\def\csname GW250204_052240_GSTLALHANFORDSNR\endcsname{\reviewed{\ensuremath{4.7}}}
\expandafter\def\csname GW250204_055259_GSTLALHANFORDSNR\endcsname{\reviewed{\ensuremath{8.0}}}
\expandafter\def\csname GW250205_103541_GSTLALHANFORDSNR\endcsname{\reviewed{\ensuremath{7.7}}}
\expandafter\def\csname GW250205_215215_GSTLALHANFORDSNR\endcsname{\reviewed{\ensuremath{6.7}}}
\expandafter\def\csname GW250206_212530_GSTLALHANFORDSNR\endcsname{\reviewed{\ensuremath{5.4}}}
\expandafter\def\csname GW250207_115645_GSTLALHANFORDSNR\endcsname{\reviewed{\text{--}}}
\expandafter\def\csname GW250207_160944_GSTLALHANFORDSNR\endcsname{\reviewed{\ensuremath{7.5}}}
\expandafter\def\csname GW250208_035106_GSTLALHANFORDSNR\endcsname{\reviewed{\ensuremath{6.8}}}
\expandafter\def\csname GW250208_112702_GSTLALHANFORDSNR\endcsname{\reviewed{\ensuremath{4.6}}}
\expandafter\def\csname GW250209_211438_GSTLALHANFORDSNR\endcsname{\reviewed{\ensuremath{5.7}}}
\expandafter\def\csname GW250210_123213_GSTLALHANFORDSNR\endcsname{\reviewed{\ensuremath{34.2}}}
\expandafter\def\csname GW250211_022546_GSTLALHANFORDSNR\endcsname{\reviewed{\ensuremath{5.9}}}
\expandafter\def\csname GW250211_043543_GSTLALHANFORDSNR\endcsname{\reviewed{\ensuremath{4.9}}}
\expandafter\def\csname GW250213_151127_GSTLALHANFORDSNR\endcsname{\reviewed{\ensuremath{8.1}}}
\expandafter\def\csname GW250226_224838_GSTLALHANFORDSNR\endcsname{\reviewed{\ensuremath{8.4}}}
\expandafter\def\csname GW250227_001245_GSTLALHANFORDSNR\endcsname{\reviewed{\text{--}}}
\expandafter\def\csname GW250228_013839_GSTLALHANFORDSNR\endcsname{\reviewed{\ensuremath{5.3}}}
\expandafter\def\csname GW250304_014131_GSTLALHANFORDSNR\endcsname{\reviewed{\ensuremath{5.8}}}
\expandafter\def\csname GW250304_062245_GSTLALHANFORDSNR\endcsname{\reviewed{\ensuremath{5.4}}}
\expandafter\def\csname GW250313_022623_GSTLALHANFORDSNR\endcsname{\reviewed{\ensuremath{6.6}}}
\expandafter\def\csname GW250315_015805_GSTLALHANFORDSNR\endcsname{\reviewed{\ensuremath{6.1}}}
\expandafter\def\csname GW250319_062536_GSTLALHANFORDSNR\endcsname{\reviewed{\ensuremath{6.8}}}
\expandafter\def\csname GW250319_125814_GSTLALHANFORDSNR\endcsname{\reviewed{\ensuremath{5.7}}}
\expandafter\def\csname GW250321_024326_GSTLALHANFORDSNR\endcsname{\reviewed{\ensuremath{4.8}}}
\expandafter\def\csname GW250326_015406_GSTLALHANFORDSNR\endcsname{\reviewed{\ensuremath{5.6}}}
\expandafter\def\csname GW250327_015331_GSTLALHANFORDSNR\endcsname{\reviewed{\ensuremath{6.3}}}
\expandafter\def\csname GW250328_054027_GSTLALHANFORDSNR\endcsname{\reviewed{\ensuremath{17.2}}}
\expandafter\def\csname GW250331_013448_GSTLALHANFORDSNR\endcsname{\reviewed{\ensuremath{22.3}}}
\expandafter\def\csname GW250619_203353_GSTLALHANFORDSNR\endcsname{\reviewed{\text{--}}}
\expandafter\def\csname GW250628_182319_GSTLALHANFORDSNR\endcsname{\reviewed{\ensuremath{8.9}}}
\expandafter\def\csname GW250629_055036_GSTLALHANFORDSNR\endcsname{\reviewed{\ensuremath{6.2}}}
\expandafter\def\csname GW250629_121304_GSTLALHANFORDSNR\endcsname{\reviewed{\ensuremath{5.2}}}
\expandafter\def\csname GW250701_203440_GSTLALHANFORDSNR\endcsname{\reviewed{\text{--}}}
\expandafter\def\csname GW250701_231746_GSTLALHANFORDSNR\endcsname{\reviewed{\text{--}}}
\expandafter\def\csname GW250702_133200_GSTLALHANFORDSNR\endcsname{\reviewed{\ensuremath{5.7}}}
\expandafter\def\csname GW250704_043048_GSTLALHANFORDSNR\endcsname{\reviewed{\ensuremath{8.8}}}
\expandafter\def\csname GW250704_132820_GSTLALHANFORDSNR\endcsname{\reviewed{\ensuremath{4.8}}}
\expandafter\def\csname GW250705_162956_GSTLALHANFORDSNR\endcsname{\reviewed{\ensuremath{8.9}}}
\expandafter\def\csname GW250711_032725_GSTLALHANFORDSNR\endcsname{\reviewed{\ensuremath{6.7}}}
\expandafter\def\csname GW250711_064646_GSTLALHANFORDSNR\endcsname{\reviewed{\text{--}}}
\expandafter\def\csname GW250712_142532_GSTLALHANFORDSNR\endcsname{\reviewed{\ensuremath{9.5}}}
\expandafter\def\csname GW250717_090104_GSTLALHANFORDSNR\endcsname{\reviewed{\ensuremath{6.1}}}
\expandafter\def\csname GW250725_040944_GSTLALHANFORDSNR\endcsname{\reviewed{\text{--}}}
\expandafter\def\csname GW250725_042050_GSTLALHANFORDSNR\endcsname{\reviewed{\ensuremath{5.9}}}
\expandafter\def\csname GW250726_082815_GSTLALHANFORDSNR\endcsname{\reviewed{\ensuremath{8.6}}}
\expandafter\def\csname GW250727_180329_GSTLALHANFORDSNR\endcsname{\reviewed{\ensuremath{8.9}}}
\expandafter\def\csname GW250727_200148_GSTLALHANFORDSNR\endcsname{\reviewed{\ensuremath{6.4}}}
\expandafter\def\csname GW250727_220426_GSTLALHANFORDSNR\endcsname{\reviewed{\ensuremath{6.9}}}
\expandafter\def\csname GW250802_202512_GSTLALHANFORDSNR\endcsname{\reviewed{\ensuremath{5.9}}}
\expandafter\def\csname GW250802_223937_GSTLALHANFORDSNR\endcsname{\reviewed{\ensuremath{4.0}}}
\expandafter\def\csname GW250804_005531_GSTLALHANFORDSNR\endcsname{\reviewed{\text{--}}}
\expandafter\def\csname GW250805_134908_GSTLALHANFORDSNR\endcsname{\reviewed{\text{--}}}
\expandafter\def\csname GW250806_074831_GSTLALHANFORDSNR\endcsname{\reviewed{\ensuremath{8.2}}}
\expandafter\def\csname GW250810_024336_GSTLALHANFORDSNR\endcsname{\reviewed{\ensuremath{5.3}}}
\expandafter\def\csname GW250810_091103_GSTLALHANFORDSNR\endcsname{\reviewed{\text{--}}}
\expandafter\def\csname GW250810_142357_GSTLALHANFORDSNR\endcsname{\reviewed{\ensuremath{11.7}}}
\expandafter\def\csname GW250813_021200_GSTLALHANFORDSNR\endcsname{\reviewed{\ensuremath{16.9}}}
\expandafter\def\csname GW250815_155141_GSTLALHANFORDSNR\endcsname{\reviewed{\ensuremath{5.5}}}
\expandafter\def\csname GW250816_090243_GSTLALHANFORDSNR\endcsname{\reviewed{\text{--}}}
\expandafter\def\csname GW250818_020858_GSTLALHANFORDSNR\endcsname{\reviewed{\ensuremath{9.5}}}
\expandafter\def\csname GW250827_012757_GSTLALHANFORDSNR\endcsname{\reviewed{\ensuremath{8.4}}}
\expandafter\def\csname GW250827_224940_GSTLALHANFORDSNR\endcsname{\reviewed{\ensuremath{7.7}}}
\expandafter\def\csname GW250830_032709_GSTLALHANFORDSNR\endcsname{\reviewed{\ensuremath{8.7}}}
\expandafter\def\csname GW250830_102418_GSTLALHANFORDSNR\endcsname{\reviewed{\ensuremath{13.5}}}
\expandafter\def\csname GW250901_185941_GSTLALHANFORDSNR\endcsname{\reviewed{\ensuremath{5.7}}}
\expandafter\def\csname GW250903_191818_GSTLALHANFORDSNR\endcsname{\reviewed{\ensuremath{4.7}}}
\expandafter\def\csname GW250904_033307_GSTLALHANFORDSNR\endcsname{\reviewed{\ensuremath{7.6}}}
\expandafter\def\csname GW250904_102208_GSTLALHANFORDSNR\endcsname{\reviewed{\ensuremath{7.9}}}
\expandafter\def\csname GW250904_134952_GSTLALHANFORDSNR\endcsname{\reviewed{\ensuremath{8.0}}}
\expandafter\def\csname GW250906_122359_GSTLALHANFORDSNR\endcsname{\reviewed{\ensuremath{9.2}}}
\expandafter\def\csname GW250908_143428_GSTLALHANFORDSNR\endcsname{\reviewed{\ensuremath{9.3}}}
\expandafter\def\csname GW250911_074639_GSTLALHANFORDSNR\endcsname{\reviewed{\ensuremath{7.2}}}
\expandafter\def\csname GW250912_064008_GSTLALHANFORDSNR\endcsname{\reviewed{\text{--}}}
\expandafter\def\csname GW250912_200417_GSTLALHANFORDSNR\endcsname{\reviewed{\text{--}}}
\expandafter\def\csname GW250917_132154_GSTLALHANFORDSNR\endcsname{\reviewed{\ensuremath{13.3}}}
\expandafter\def\csname GW250926_021111_GSTLALHANFORDSNR\endcsname{\reviewed{\ensuremath{5.3}}}
\expandafter\def\csname GW250927_152448_GSTLALHANFORDSNR\endcsname{\reviewed{\ensuremath{5.2}}}
\expandafter\def\csname GW250927_173041_GSTLALHANFORDSNR\endcsname{\reviewed{\ensuremath{4.0}}}
\expandafter\def\csname GW250929_002732_GSTLALHANFORDSNR\endcsname{\reviewed{\ensuremath{5.4}}}
\expandafter\def\csname GW250929_024108_GSTLALHANFORDSNR\endcsname{\reviewed{\ensuremath{6.9}}}
\expandafter\def\csname GW251006_233717_GSTLALHANFORDSNR\endcsname{\reviewed{\text{--}}}
\expandafter\def\csname GW251007_073016_GSTLALHANFORDSNR\endcsname{\reviewed{\text{--}}}
\expandafter\def\csname GW251013_024414_GSTLALHANFORDSNR\endcsname{\reviewed{\ensuremath{8.5}}}
\expandafter\def\csname GW251014_113323_GSTLALHANFORDSNR\endcsname{\reviewed{\ensuremath{11.3}}}
\expandafter\def\csname GW251016_125505_GSTLALHANFORDSNR\endcsname{\reviewed{\ensuremath{5.9}}}
\expandafter\def\csname GW251018_152547_GSTLALHANFORDSNR\endcsname{\reviewed{\ensuremath{9.4}}}
\expandafter\def\csname GW251021_032215_GSTLALHANFORDSNR\endcsname{\reviewed{\ensuremath{8.5}}}
\expandafter\def\csname GW251026_211605_GSTLALHANFORDSNR\endcsname{\reviewed{\ensuremath{8.7}}}
\expandafter\def\csname GW251031_185915_GSTLALHANFORDSNR\endcsname{\reviewed{\ensuremath{11.6}}}
\expandafter\def\csname GW251103_220526_GSTLALHANFORDSNR\endcsname{\reviewed{\ensuremath{7.6}}}
\expandafter\def\csname GW251105_125919_GSTLALHANFORDSNR\endcsname{\reviewed{\ensuremath{7.1}}}
\expandafter\def\csname GW251108_103243_GSTLALHANFORDSNR\endcsname{\reviewed{\ensuremath{8.4}}}
\expandafter\def\csname GW251108_173726_GSTLALHANFORDSNR\endcsname{\reviewed{\ensuremath{6.6}}}
\expandafter\def\csname GW251108_191328_GSTLALHANFORDSNR\endcsname{\reviewed{\ensuremath{7.2}}}
\expandafter\def\csname GW251110_054357_GSTLALHANFORDSNR\endcsname{\reviewed{\ensuremath{6.2}}}
\expandafter\def\csname GW251116_232221_GSTLALHANFORDSNR\endcsname{\reviewed{\ensuremath{11.2}}}
\expandafter\def\csname GW251117_213833_GSTLALHANFORDSNR\endcsname{\reviewed{\ensuremath{9.5}}}
\newcommand{\GSTLALHANFORDSNR}[1]{\csname #1_GSTLALHANFORDSNR\endcsname}

\expandafter\def\csname GW250129_035022_GSTLALVIRGOSNR\endcsname{\reviewed{\text{--}}}
\expandafter\def\csname GW250129_170803_GSTLALVIRGOSNR\endcsname{\reviewed{\text{--}}}
\expandafter\def\csname GW250131_031041_GSTLALVIRGOSNR\endcsname{\reviewed{\text{--}}}
\expandafter\def\csname GW250202_184902_GSTLALVIRGOSNR\endcsname{\reviewed{\text{--}}}
\expandafter\def\csname GW250204_052240_GSTLALVIRGOSNR\endcsname{\reviewed{\text{--}}}
\expandafter\def\csname GW250204_055259_GSTLALVIRGOSNR\endcsname{\reviewed{\text{--}}}
\expandafter\def\csname GW250205_103541_GSTLALVIRGOSNR\endcsname{\reviewed{\ensuremath{4.4}}}
\expandafter\def\csname GW250205_215215_GSTLALVIRGOSNR\endcsname{\reviewed{\text{--}}}
\expandafter\def\csname GW250206_212530_GSTLALVIRGOSNR\endcsname{\reviewed{\text{--}}}
\expandafter\def\csname GW250207_115645_GSTLALVIRGOSNR\endcsname{\reviewed{\ensuremath{8.1}}}
\expandafter\def\csname GW250207_160944_GSTLALVIRGOSNR\endcsname{\reviewed{\text{--}}}
\expandafter\def\csname GW250208_035106_GSTLALVIRGOSNR\endcsname{\reviewed{\text{--}}}
\expandafter\def\csname GW250208_112702_GSTLALVIRGOSNR\endcsname{\reviewed{\text{--}}}
\expandafter\def\csname GW250209_211438_GSTLALVIRGOSNR\endcsname{\reviewed{\text{--}}}
\expandafter\def\csname GW250210_123213_GSTLALVIRGOSNR\endcsname{\reviewed{\text{--}}}
\expandafter\def\csname GW250211_022546_GSTLALVIRGOSNR\endcsname{\reviewed{\text{--}}}
\expandafter\def\csname GW250211_043543_GSTLALVIRGOSNR\endcsname{\reviewed{\text{--}}}
\expandafter\def\csname GW250213_151127_GSTLALVIRGOSNR\endcsname{\reviewed{\text{--}}}
\expandafter\def\csname GW250226_224838_GSTLALVIRGOSNR\endcsname{\reviewed{\text{--}}}
\expandafter\def\csname GW250227_001245_GSTLALVIRGOSNR\endcsname{\reviewed{\text{--}}}
\expandafter\def\csname GW250228_013839_GSTLALVIRGOSNR\endcsname{\reviewed{\text{--}}}
\expandafter\def\csname GW250304_014131_GSTLALVIRGOSNR\endcsname{\reviewed{\text{--}}}
\expandafter\def\csname GW250304_062245_GSTLALVIRGOSNR\endcsname{\reviewed{\text{--}}}
\expandafter\def\csname GW250313_022623_GSTLALVIRGOSNR\endcsname{\reviewed{\text{--}}}
\expandafter\def\csname GW250315_015805_GSTLALVIRGOSNR\endcsname{\reviewed{\text{--}}}
\expandafter\def\csname GW250319_062536_GSTLALVIRGOSNR\endcsname{\reviewed{\text{--}}}
\expandafter\def\csname GW250319_125814_GSTLALVIRGOSNR\endcsname{\reviewed{\text{--}}}
\expandafter\def\csname GW250321_024326_GSTLALVIRGOSNR\endcsname{\reviewed{\text{--}}}
\expandafter\def\csname GW250326_015406_GSTLALVIRGOSNR\endcsname{\reviewed{\text{--}}}
\expandafter\def\csname GW250327_015331_GSTLALVIRGOSNR\endcsname{\reviewed{\text{--}}}
\expandafter\def\csname GW250328_054027_GSTLALVIRGOSNR\endcsname{\reviewed{\ensuremath{4.2}}}
\expandafter\def\csname GW250331_013448_GSTLALVIRGOSNR\endcsname{\reviewed{\ensuremath{5.0}}}
\expandafter\def\csname GW250619_203353_GSTLALVIRGOSNR\endcsname{\reviewed{\ensuremath{4.0}}}
\expandafter\def\csname GW250628_182319_GSTLALVIRGOSNR\endcsname{\reviewed{\text{--}}}
\expandafter\def\csname GW250629_055036_GSTLALVIRGOSNR\endcsname{\reviewed{\text{--}}}
\expandafter\def\csname GW250629_121304_GSTLALVIRGOSNR\endcsname{\reviewed{\text{--}}}
\expandafter\def\csname GW250701_203440_GSTLALVIRGOSNR\endcsname{\reviewed{\text{--}}}
\expandafter\def\csname GW250701_231746_GSTLALVIRGOSNR\endcsname{\reviewed{\text{--}}}
\expandafter\def\csname GW250702_133200_GSTLALVIRGOSNR\endcsname{\reviewed{\text{--}}}
\expandafter\def\csname GW250704_043048_GSTLALVIRGOSNR\endcsname{\reviewed{\text{--}}}
\expandafter\def\csname GW250704_132820_GSTLALVIRGOSNR\endcsname{\reviewed{\text{--}}}
\expandafter\def\csname GW250705_162956_GSTLALVIRGOSNR\endcsname{\reviewed{\text{--}}}
\expandafter\def\csname GW250711_032725_GSTLALVIRGOSNR\endcsname{\reviewed{\text{--}}}
\expandafter\def\csname GW250711_064646_GSTLALVIRGOSNR\endcsname{\reviewed{\text{--}}}
\expandafter\def\csname GW250712_142532_GSTLALVIRGOSNR\endcsname{\reviewed{\text{--}}}
\expandafter\def\csname GW250717_090104_GSTLALVIRGOSNR\endcsname{\reviewed{\text{--}}}
\expandafter\def\csname GW250725_040944_GSTLALVIRGOSNR\endcsname{\reviewed{\ensuremath{8.6}}}
\expandafter\def\csname GW250725_042050_GSTLALVIRGOSNR\endcsname{\reviewed{\text{--}}}
\expandafter\def\csname GW250726_082815_GSTLALVIRGOSNR\endcsname{\reviewed{\text{--}}}
\expandafter\def\csname GW250727_180329_GSTLALVIRGOSNR\endcsname{\reviewed{\text{--}}}
\expandafter\def\csname GW250727_200148_GSTLALVIRGOSNR\endcsname{\reviewed{\ensuremath{7.9}}}
\expandafter\def\csname GW250727_220426_GSTLALVIRGOSNR\endcsname{\reviewed{\text{--}}}
\expandafter\def\csname GW250802_202512_GSTLALVIRGOSNR\endcsname{\reviewed{\text{--}}}
\expandafter\def\csname GW250802_223937_GSTLALVIRGOSNR\endcsname{\reviewed{\text{--}}}
\expandafter\def\csname GW250804_005531_GSTLALVIRGOSNR\endcsname{\reviewed{\text{--}}}
\expandafter\def\csname GW250805_134908_GSTLALVIRGOSNR\endcsname{\reviewed{\text{--}}}
\expandafter\def\csname GW250806_074831_GSTLALVIRGOSNR\endcsname{\reviewed{\ensuremath{4.1}}}
\expandafter\def\csname GW250810_024336_GSTLALVIRGOSNR\endcsname{\reviewed{\text{--}}}
\expandafter\def\csname GW250810_091103_GSTLALVIRGOSNR\endcsname{\reviewed{\text{--}}}
\expandafter\def\csname GW250810_142357_GSTLALVIRGOSNR\endcsname{\reviewed{\ensuremath{4.8}}}
\expandafter\def\csname GW250813_021200_GSTLALVIRGOSNR\endcsname{\reviewed{\ensuremath{5.0}}}
\expandafter\def\csname GW250815_155141_GSTLALVIRGOSNR\endcsname{\reviewed{\text{--}}}
\expandafter\def\csname GW250816_090243_GSTLALVIRGOSNR\endcsname{\reviewed{\text{--}}}
\expandafter\def\csname GW250818_020858_GSTLALVIRGOSNR\endcsname{\reviewed{\text{--}}}
\expandafter\def\csname GW250827_012757_GSTLALVIRGOSNR\endcsname{\reviewed{\text{--}}}
\expandafter\def\csname GW250827_224940_GSTLALVIRGOSNR\endcsname{\reviewed{\text{--}}}
\expandafter\def\csname GW250830_032709_GSTLALVIRGOSNR\endcsname{\reviewed{\text{--}}}
\expandafter\def\csname GW250830_102418_GSTLALVIRGOSNR\endcsname{\reviewed{\ensuremath{5.9}}}
\expandafter\def\csname GW250901_185941_GSTLALVIRGOSNR\endcsname{\reviewed{\text{--}}}
\expandafter\def\csname GW250903_191818_GSTLALVIRGOSNR\endcsname{\reviewed{\text{--}}}
\expandafter\def\csname GW250904_033307_GSTLALVIRGOSNR\endcsname{\reviewed{\text{--}}}
\expandafter\def\csname GW250904_102208_GSTLALVIRGOSNR\endcsname{\reviewed{\text{--}}}
\expandafter\def\csname GW250904_134952_GSTLALVIRGOSNR\endcsname{\reviewed{\text{--}}}
\expandafter\def\csname GW250906_122359_GSTLALVIRGOSNR\endcsname{\reviewed{\text{--}}}
\expandafter\def\csname GW250908_143428_GSTLALVIRGOSNR\endcsname{\reviewed{\ensuremath{4.2}}}
\expandafter\def\csname GW250911_074639_GSTLALVIRGOSNR\endcsname{\reviewed{\text{--}}}
\expandafter\def\csname GW250912_064008_GSTLALVIRGOSNR\endcsname{\reviewed{\ensuremath{7.2}}}
\expandafter\def\csname GW250912_200417_GSTLALVIRGOSNR\endcsname{\reviewed{\ensuremath{4.0}}}
\expandafter\def\csname GW250917_132154_GSTLALVIRGOSNR\endcsname{\reviewed{\text{--}}}
\expandafter\def\csname GW250926_021111_GSTLALVIRGOSNR\endcsname{\reviewed{\text{--}}}
\expandafter\def\csname GW250927_152448_GSTLALVIRGOSNR\endcsname{\reviewed{\ensuremath{6.4}}}
\expandafter\def\csname GW250927_173041_GSTLALVIRGOSNR\endcsname{\reviewed{\text{--}}}
\expandafter\def\csname GW250929_002732_GSTLALVIRGOSNR\endcsname{\reviewed{\text{--}}}
\expandafter\def\csname GW250929_024108_GSTLALVIRGOSNR\endcsname{\reviewed{\text{--}}}
\expandafter\def\csname GW251006_233717_GSTLALVIRGOSNR\endcsname{\reviewed{\text{--}}}
\expandafter\def\csname GW251007_073016_GSTLALVIRGOSNR\endcsname{\reviewed{\text{--}}}
\expandafter\def\csname GW251013_024414_GSTLALVIRGOSNR\endcsname{\reviewed{\text{--}}}
\expandafter\def\csname GW251014_113323_GSTLALVIRGOSNR\endcsname{\reviewed{\text{--}}}
\expandafter\def\csname GW251016_125505_GSTLALVIRGOSNR\endcsname{\reviewed{\text{--}}}
\expandafter\def\csname GW251018_152547_GSTLALVIRGOSNR\endcsname{\reviewed{\text{--}}}
\expandafter\def\csname GW251021_032215_GSTLALVIRGOSNR\endcsname{\reviewed{\text{--}}}
\expandafter\def\csname GW251026_211605_GSTLALVIRGOSNR\endcsname{\reviewed{\text{--}}}
\expandafter\def\csname GW251031_185915_GSTLALVIRGOSNR\endcsname{\reviewed{\text{--}}}
\expandafter\def\csname GW251103_220526_GSTLALVIRGOSNR\endcsname{\reviewed{\text{--}}}
\expandafter\def\csname GW251105_125919_GSTLALVIRGOSNR\endcsname{\reviewed{\text{--}}}
\expandafter\def\csname GW251108_103243_GSTLALVIRGOSNR\endcsname{\reviewed{\text{--}}}
\expandafter\def\csname GW251108_173726_GSTLALVIRGOSNR\endcsname{\reviewed{\text{--}}}
\expandafter\def\csname GW251108_191328_GSTLALVIRGOSNR\endcsname{\reviewed{\text{--}}}
\expandafter\def\csname GW251110_054357_GSTLALVIRGOSNR\endcsname{\reviewed{\text{--}}}
\expandafter\def\csname GW251116_232221_GSTLALVIRGOSNR\endcsname{\reviewed{\text{--}}}
\expandafter\def\csname GW251117_213833_GSTLALVIRGOSNR\endcsname{\reviewed{\text{--}}}
\newcommand{\GSTLALVIRGOSNR}[1]{\csname #1_GSTLALVIRGOSNR\endcsname}

\expandafter\def\csname GW250129_035022_GSTLALMEETSFARTHRESH\endcsname{\reviewed{\it }}
\expandafter\def\csname GW250129_170803_GSTLALMEETSFARTHRESH\endcsname{\reviewed{\it }}
\expandafter\def\csname GW250131_031041_GSTLALMEETSFARTHRESH\endcsname{\reviewed{\it }}
\expandafter\def\csname GW250202_184902_GSTLALMEETSFARTHRESH\endcsname{\reviewed{}}
\expandafter\def\csname GW250204_052240_GSTLALMEETSFARTHRESH\endcsname{\reviewed{\it }}
\expandafter\def\csname GW250204_055259_GSTLALMEETSFARTHRESH\endcsname{\reviewed{}}
\expandafter\def\csname GW250205_103541_GSTLALMEETSFARTHRESH\endcsname{\reviewed{}}
\expandafter\def\csname GW250205_215215_GSTLALMEETSFARTHRESH\endcsname{\reviewed{}}
\expandafter\def\csname GW250206_212530_GSTLALMEETSFARTHRESH\endcsname{\reviewed{\it }}
\expandafter\def\csname GW250207_115645_GSTLALMEETSFARTHRESH\endcsname{\reviewed{}}
\expandafter\def\csname GW250207_160944_GSTLALMEETSFARTHRESH\endcsname{\reviewed{\it }}
\expandafter\def\csname GW250208_035106_GSTLALMEETSFARTHRESH\endcsname{\reviewed{}}
\expandafter\def\csname GW250208_112702_GSTLALMEETSFARTHRESH\endcsname{\reviewed{\it }}
\expandafter\def\csname GW250209_211438_GSTLALMEETSFARTHRESH\endcsname{\reviewed{\it }}
\expandafter\def\csname GW250210_123213_GSTLALMEETSFARTHRESH\endcsname{\reviewed{}}
\expandafter\def\csname GW250211_022546_GSTLALMEETSFARTHRESH\endcsname{\reviewed{}}
\expandafter\def\csname GW250211_043543_GSTLALMEETSFARTHRESH\endcsname{\reviewed{}}
\expandafter\def\csname GW250213_151127_GSTLALMEETSFARTHRESH\endcsname{\reviewed{}}
\expandafter\def\csname GW250226_224838_GSTLALMEETSFARTHRESH\endcsname{\reviewed{}}
\expandafter\def\csname GW250227_001245_GSTLALMEETSFARTHRESH\endcsname{\reviewed{}}
\expandafter\def\csname GW250228_013839_GSTLALMEETSFARTHRESH\endcsname{\reviewed{\it }}
\expandafter\def\csname GW250304_014131_GSTLALMEETSFARTHRESH\endcsname{\reviewed{\it }}
\expandafter\def\csname GW250304_062245_GSTLALMEETSFARTHRESH\endcsname{\reviewed{\it }}
\expandafter\def\csname GW250313_022623_GSTLALMEETSFARTHRESH\endcsname{\reviewed{\it }}
\expandafter\def\csname GW250315_015805_GSTLALMEETSFARTHRESH\endcsname{\reviewed{\it }}
\expandafter\def\csname GW250319_062536_GSTLALMEETSFARTHRESH\endcsname{\reviewed{}}
\expandafter\def\csname GW250319_125814_GSTLALMEETSFARTHRESH\endcsname{\reviewed{\it }}
\expandafter\def\csname GW250321_024326_GSTLALMEETSFARTHRESH\endcsname{\reviewed{\it }}
\expandafter\def\csname GW250326_015406_GSTLALMEETSFARTHRESH\endcsname{\reviewed{}}
\expandafter\def\csname GW250327_015331_GSTLALMEETSFARTHRESH\endcsname{\reviewed{\it }}
\expandafter\def\csname GW250328_054027_GSTLALMEETSFARTHRESH\endcsname{\reviewed{}}
\expandafter\def\csname GW250331_013448_GSTLALMEETSFARTHRESH\endcsname{\reviewed{}}
\expandafter\def\csname GW250619_203353_GSTLALMEETSFARTHRESH\endcsname{\reviewed{\it }}
\expandafter\def\csname GW250628_182319_GSTLALMEETSFARTHRESH\endcsname{\reviewed{}}
\expandafter\def\csname GW250629_055036_GSTLALMEETSFARTHRESH\endcsname{\reviewed{}}
\expandafter\def\csname GW250629_121304_GSTLALMEETSFARTHRESH\endcsname{\reviewed{}}
\expandafter\def\csname GW250701_203440_GSTLALMEETSFARTHRESH\endcsname{\reviewed{}}
\expandafter\def\csname GW250701_231746_GSTLALMEETSFARTHRESH\endcsname{\reviewed{}}
\expandafter\def\csname GW250702_133200_GSTLALMEETSFARTHRESH\endcsname{\reviewed{}}
\expandafter\def\csname GW250704_043048_GSTLALMEETSFARTHRESH\endcsname{\reviewed{}}
\expandafter\def\csname GW250704_132820_GSTLALMEETSFARTHRESH\endcsname{\reviewed{\it }}
\expandafter\def\csname GW250705_162956_GSTLALMEETSFARTHRESH\endcsname{\reviewed{}}
\expandafter\def\csname GW250711_032725_GSTLALMEETSFARTHRESH\endcsname{\reviewed{}}
\expandafter\def\csname GW250711_064646_GSTLALMEETSFARTHRESH\endcsname{\reviewed{}}
\expandafter\def\csname GW250712_142532_GSTLALMEETSFARTHRESH\endcsname{\reviewed{}}
\expandafter\def\csname GW250717_090104_GSTLALMEETSFARTHRESH\endcsname{\reviewed{\it }}
\expandafter\def\csname GW250725_040944_GSTLALMEETSFARTHRESH\endcsname{\reviewed{}}
\expandafter\def\csname GW250725_042050_GSTLALMEETSFARTHRESH\endcsname{\reviewed{}}
\expandafter\def\csname GW250726_082815_GSTLALMEETSFARTHRESH\endcsname{\reviewed{}}
\expandafter\def\csname GW250727_180329_GSTLALMEETSFARTHRESH\endcsname{\reviewed{}}
\expandafter\def\csname GW250727_200148_GSTLALMEETSFARTHRESH\endcsname{\reviewed{}}
\expandafter\def\csname GW250727_220426_GSTLALMEETSFARTHRESH\endcsname{\reviewed{\it }}
\expandafter\def\csname GW250802_202512_GSTLALMEETSFARTHRESH\endcsname{\reviewed{\it }}
\expandafter\def\csname GW250802_223937_GSTLALMEETSFARTHRESH\endcsname{\reviewed{\it }}
\expandafter\def\csname GW250804_005531_GSTLALMEETSFARTHRESH\endcsname{\reviewed{}}
\expandafter\def\csname GW250805_134908_GSTLALMEETSFARTHRESH\endcsname{\reviewed{}}
\expandafter\def\csname GW250806_074831_GSTLALMEETSFARTHRESH\endcsname{\reviewed{\it }}
\expandafter\def\csname GW250810_024336_GSTLALMEETSFARTHRESH\endcsname{\reviewed{\it }}
\expandafter\def\csname GW250810_091103_GSTLALMEETSFARTHRESH\endcsname{\reviewed{}}
\expandafter\def\csname GW250810_142357_GSTLALMEETSFARTHRESH\endcsname{\reviewed{}}
\expandafter\def\csname GW250813_021200_GSTLALMEETSFARTHRESH\endcsname{\reviewed{}}
\expandafter\def\csname GW250815_155141_GSTLALMEETSFARTHRESH\endcsname{\reviewed{\it }}
\expandafter\def\csname GW250816_090243_GSTLALMEETSFARTHRESH\endcsname{\reviewed{}}
\expandafter\def\csname GW250818_020858_GSTLALMEETSFARTHRESH\endcsname{\reviewed{}}
\expandafter\def\csname GW250827_012757_GSTLALMEETSFARTHRESH\endcsname{\reviewed{}}
\expandafter\def\csname GW250827_224940_GSTLALMEETSFARTHRESH\endcsname{\reviewed{}}
\expandafter\def\csname GW250830_032709_GSTLALMEETSFARTHRESH\endcsname{\reviewed{}}
\expandafter\def\csname GW250830_102418_GSTLALMEETSFARTHRESH\endcsname{\reviewed{}}
\expandafter\def\csname GW250901_185941_GSTLALMEETSFARTHRESH\endcsname{\reviewed{}}
\expandafter\def\csname GW250903_191818_GSTLALMEETSFARTHRESH\endcsname{\reviewed{\it }}
\expandafter\def\csname GW250904_033307_GSTLALMEETSFARTHRESH\endcsname{\reviewed{}}
\expandafter\def\csname GW250904_102208_GSTLALMEETSFARTHRESH\endcsname{\reviewed{}}
\expandafter\def\csname GW250904_134952_GSTLALMEETSFARTHRESH\endcsname{\reviewed{}}
\expandafter\def\csname GW250906_122359_GSTLALMEETSFARTHRESH\endcsname{\reviewed{}}
\expandafter\def\csname GW250908_143428_GSTLALMEETSFARTHRESH\endcsname{\reviewed{}}
\expandafter\def\csname GW250911_074639_GSTLALMEETSFARTHRESH\endcsname{\reviewed{}}
\expandafter\def\csname GW250912_064008_GSTLALMEETSFARTHRESH\endcsname{\reviewed{}}
\expandafter\def\csname GW250912_200417_GSTLALMEETSFARTHRESH\endcsname{\reviewed{\it }}
\expandafter\def\csname GW250917_132154_GSTLALMEETSFARTHRESH\endcsname{\reviewed{}}
\expandafter\def\csname GW250926_021111_GSTLALMEETSFARTHRESH\endcsname{\reviewed{\it }}
\expandafter\def\csname GW250927_152448_GSTLALMEETSFARTHRESH\endcsname{\reviewed{}}
\expandafter\def\csname GW250927_173041_GSTLALMEETSFARTHRESH\endcsname{\reviewed{}}
\expandafter\def\csname GW250929_002732_GSTLALMEETSFARTHRESH\endcsname{\reviewed{}}
\expandafter\def\csname GW250929_024108_GSTLALMEETSFARTHRESH\endcsname{\reviewed{\it }}
\expandafter\def\csname GW251006_233717_GSTLALMEETSFARTHRESH\endcsname{\reviewed{}}
\expandafter\def\csname GW251007_073016_GSTLALMEETSFARTHRESH\endcsname{\reviewed{}}
\expandafter\def\csname GW251013_024414_GSTLALMEETSFARTHRESH\endcsname{\reviewed{}}
\expandafter\def\csname GW251014_113323_GSTLALMEETSFARTHRESH\endcsname{\reviewed{}}
\expandafter\def\csname GW251016_125505_GSTLALMEETSFARTHRESH\endcsname{\reviewed{\it }}
\expandafter\def\csname GW251018_152547_GSTLALMEETSFARTHRESH\endcsname{\reviewed{}}
\expandafter\def\csname GW251021_032215_GSTLALMEETSFARTHRESH\endcsname{\reviewed{}}
\expandafter\def\csname GW251026_211605_GSTLALMEETSFARTHRESH\endcsname{\reviewed{}}
\expandafter\def\csname GW251031_185915_GSTLALMEETSFARTHRESH\endcsname{\reviewed{}}
\expandafter\def\csname GW251103_220526_GSTLALMEETSFARTHRESH\endcsname{\reviewed{}}
\expandafter\def\csname GW251105_125919_GSTLALMEETSFARTHRESH\endcsname{\reviewed{}}
\expandafter\def\csname GW251108_103243_GSTLALMEETSFARTHRESH\endcsname{\reviewed{}}
\expandafter\def\csname GW251108_173726_GSTLALMEETSFARTHRESH\endcsname{\reviewed{\it }}
\expandafter\def\csname GW251108_191328_GSTLALMEETSFARTHRESH\endcsname{\reviewed{}}
\expandafter\def\csname GW251110_054357_GSTLALMEETSFARTHRESH\endcsname{\reviewed{\it }}
\expandafter\def\csname GW251116_232221_GSTLALMEETSFARTHRESH\endcsname{\reviewed{}}
\expandafter\def\csname GW251117_213833_GSTLALMEETSFARTHRESH\endcsname{\reviewed{}}
\newcommand{\GSTLALMEETSFARTHRESH}[1]{\csname #1_GSTLALMEETSFARTHRESH\endcsname}

\expandafter\def\csname GW250129_035022_MBTAFAR\endcsname{\reviewed{\text{--}}}
\expandafter\def\csname GW250129_170803_MBTAFAR\endcsname{\reviewed{\text{--}}}
\expandafter\def\csname GW250131_031041_MBTAFAR\endcsname{\reviewed{\text{--}}}
\expandafter\def\csname GW250202_184902_MBTAFAR\endcsname{\reviewed{\ensuremath{23}}}
\expandafter\def\csname GW250204_052240_MBTAFAR\endcsname{\reviewed{\ensuremath{6.8}}}
\expandafter\def\csname GW250204_055259_MBTAFAR\endcsname{\reviewed{\ensuremath{< \ensuremath{1.0 \times 10^{-5}}}}}
\expandafter\def\csname GW250205_103541_MBTAFAR\endcsname{\reviewed{\ensuremath{< \ensuremath{1.0 \times 10^{-5}}}}}
\expandafter\def\csname GW250205_215215_MBTAFAR\endcsname{\reviewed{\ensuremath{4.8}}}
\expandafter\def\csname GW250206_212530_MBTAFAR\endcsname{\reviewed{\ensuremath{2.7}}}
\expandafter\def\csname GW250207_115645_MBTAFAR\endcsname{\reviewed{\ensuremath{< \ensuremath{1.0 \times 10^{-5}}}}}
\expandafter\def\csname GW250207_160944_MBTAFAR\endcsname{\reviewed{\ensuremath{12}}}
\expandafter\def\csname GW250208_035106_MBTAFAR\endcsname{\reviewed{\ensuremath{9.3}}}
\expandafter\def\csname GW250208_112702_MBTAFAR\endcsname{\reviewed{\ensuremath{6.0}}}
\expandafter\def\csname GW250209_211438_MBTAFAR\endcsname{\reviewed{\ensuremath{30}}}
\expandafter\def\csname GW250210_123213_MBTAFAR\endcsname{\reviewed{\text{--}}}
\expandafter\def\csname GW250211_022546_MBTAFAR\endcsname{\reviewed{\ensuremath{< \ensuremath{1.0 \times 10^{-5}}}}}
\expandafter\def\csname GW250211_043543_MBTAFAR\endcsname{\reviewed{\ensuremath{11}}}
\expandafter\def\csname GW250213_151127_MBTAFAR\endcsname{\reviewed{\ensuremath{4.0 \times 10^{-4}}}}
\expandafter\def\csname GW250226_224838_MBTAFAR\endcsname{\reviewed{\ensuremath{0.018}}}
\expandafter\def\csname GW250227_001245_MBTAFAR\endcsname{\reviewed{\ensuremath{0.012}}}
\expandafter\def\csname GW250228_013839_MBTAFAR\endcsname{\reviewed{\text{--}}}
\expandafter\def\csname GW250304_014131_MBTAFAR\endcsname{\reviewed{\ensuremath{0.40}}}
\expandafter\def\csname GW250304_062245_MBTAFAR\endcsname{\reviewed{\ensuremath{0.77}}}
\expandafter\def\csname GW250313_022623_MBTAFAR\endcsname{\reviewed{\text{--}}}
\expandafter\def\csname GW250315_015805_MBTAFAR\endcsname{\reviewed{\text{--}}}
\expandafter\def\csname GW250319_062536_MBTAFAR\endcsname{\reviewed{\ensuremath{3.5}}}
\expandafter\def\csname GW250319_125814_MBTAFAR\endcsname{\reviewed{\ensuremath{140}}}
\expandafter\def\csname GW250321_024326_MBTAFAR\endcsname{\reviewed{\ensuremath{440}}}
\expandafter\def\csname GW250326_015406_MBTAFAR\endcsname{\reviewed{\ensuremath{0.12}}}
\expandafter\def\csname GW250327_015331_MBTAFAR\endcsname{\reviewed{\ensuremath{0.33}}}
\expandafter\def\csname GW250328_054027_MBTAFAR\endcsname{\reviewed{\ensuremath{< \ensuremath{1.0 \times 10^{-5}}}}}
\expandafter\def\csname GW250331_013448_MBTAFAR\endcsname{\reviewed{\ensuremath{< \ensuremath{1.0 \times 10^{-5}}}}}
\expandafter\def\csname GW250619_203353_MBTAFAR\endcsname{\reviewed{\text{--}}}
\expandafter\def\csname GW250628_182319_MBTAFAR\endcsname{\reviewed{\ensuremath{< \ensuremath{1.0 \times 10^{-5}}}}}
\expandafter\def\csname GW250629_055036_MBTAFAR\endcsname{\reviewed{\ensuremath{0.39}}}
\expandafter\def\csname GW250629_121304_MBTAFAR\endcsname{\reviewed{\ensuremath{0.29}}}
\expandafter\def\csname GW250701_203440_MBTAFAR\endcsname{\reviewed{\ensuremath{< \ensuremath{1.0 \times 10^{-5}}}}}
\expandafter\def\csname GW250701_231746_MBTAFAR\endcsname{\reviewed{\ensuremath{< \ensuremath{1.0 \times 10^{-5}}}}}
\expandafter\def\csname GW250702_133200_MBTAFAR\endcsname{\reviewed{\ensuremath{6.3}}}
\expandafter\def\csname GW250704_043048_MBTAFAR\endcsname{\reviewed{\ensuremath{< \ensuremath{1.0 \times 10^{-5}}}}}
\expandafter\def\csname GW250704_132820_MBTAFAR\endcsname{\reviewed{\ensuremath{3.3}}}
\expandafter\def\csname GW250705_162956_MBTAFAR\endcsname{\reviewed{\ensuremath{1.1 \times 10^{-4}}}}
\expandafter\def\csname GW250711_032725_MBTAFAR\endcsname{\reviewed{\ensuremath{0.52}}}
\expandafter\def\csname GW250711_064646_MBTAFAR\endcsname{\reviewed{\text{--}}}
\expandafter\def\csname GW250712_142532_MBTAFAR\endcsname{\reviewed{\ensuremath{3.0 \times 10^{-5}}}}
\expandafter\def\csname GW250717_090104_MBTAFAR\endcsname{\reviewed{\ensuremath{19}}}
\expandafter\def\csname GW250725_040944_MBTAFAR\endcsname{\reviewed{\ensuremath{< \ensuremath{1.0 \times 10^{-5}}}}}
\expandafter\def\csname GW250725_042050_MBTAFAR\endcsname{\reviewed{\ensuremath{0.24}}}
\expandafter\def\csname GW250726_082815_MBTAFAR\endcsname{\reviewed{\ensuremath{0.0045}}}
\expandafter\def\csname GW250727_180329_MBTAFAR\endcsname{\reviewed{\ensuremath{< \ensuremath{1.0 \times 10^{-5}}}}}
\expandafter\def\csname GW250727_200148_MBTAFAR\endcsname{\reviewed{\ensuremath{0.0067}}}
\expandafter\def\csname GW250727_220426_MBTAFAR\endcsname{\reviewed{\ensuremath{4.4}}}
\expandafter\def\csname GW250802_202512_MBTAFAR\endcsname{\reviewed{\ensuremath{3.5}}}
\expandafter\def\csname GW250802_223937_MBTAFAR\endcsname{\reviewed{\ensuremath{45}}}
\expandafter\def\csname GW250804_005531_MBTAFAR\endcsname{\reviewed{\text{--}}}
\expandafter\def\csname GW250805_134908_MBTAFAR\endcsname{\reviewed{\ensuremath{1.6}}}
\expandafter\def\csname GW250806_074831_MBTAFAR\endcsname{\reviewed{\text{--}}}
\expandafter\def\csname GW250810_024336_MBTAFAR\endcsname{\reviewed{\ensuremath{27}}}
\expandafter\def\csname GW250810_091103_MBTAFAR\endcsname{\reviewed{\text{--}}}
\expandafter\def\csname GW250810_142357_MBTAFAR\endcsname{\reviewed{\ensuremath{0.57}}}
\expandafter\def\csname GW250813_021200_MBTAFAR\endcsname{\reviewed{\ensuremath{4.4 \times 10^{-5}}}}
\expandafter\def\csname GW250815_155141_MBTAFAR\endcsname{\reviewed{\text{--}}}
\expandafter\def\csname GW250816_090243_MBTAFAR\endcsname{\reviewed{\text{--}}}
\expandafter\def\csname GW250818_020858_MBTAFAR\endcsname{\reviewed{\ensuremath{< \ensuremath{1.0 \times 10^{-5}}}}}
\expandafter\def\csname GW250827_012757_MBTAFAR\endcsname{\reviewed{\ensuremath{0.0049}}}
\expandafter\def\csname GW250827_224940_MBTAFAR\endcsname{\reviewed{\ensuremath{2.7 \times 10^{-5}}}}
\expandafter\def\csname GW250830_032709_MBTAFAR\endcsname{\reviewed{\ensuremath{1.2}}}
\expandafter\def\csname GW250830_102418_MBTAFAR\endcsname{\reviewed{\ensuremath{< \ensuremath{1.0 \times 10^{-5}}}}}
\expandafter\def\csname GW250901_185941_MBTAFAR\endcsname{\reviewed{\ensuremath{2.0}}}
\expandafter\def\csname GW250903_191818_MBTAFAR\endcsname{\reviewed{\ensuremath{110}}}
\expandafter\def\csname GW250904_033307_MBTAFAR\endcsname{\reviewed{\ensuremath{0.068}}}
\expandafter\def\csname GW250904_102208_MBTAFAR\endcsname{\reviewed{\ensuremath{6.4 \times 10^{-4}}}}
\expandafter\def\csname GW250904_134952_MBTAFAR\endcsname{\reviewed{\ensuremath{0.0072}}}
\expandafter\def\csname GW250906_122359_MBTAFAR\endcsname{\reviewed{\ensuremath{< \ensuremath{1.0 \times 10^{-5}}}}}
\expandafter\def\csname GW250908_143428_MBTAFAR\endcsname{\reviewed{\ensuremath{250}}}
\expandafter\def\csname GW250911_074639_MBTAFAR\endcsname{\reviewed{\ensuremath{< \ensuremath{1.0 \times 10^{-5}}}}}
\expandafter\def\csname GW250912_064008_MBTAFAR\endcsname{\reviewed{\ensuremath{3.5}}}
\expandafter\def\csname GW250912_200417_MBTAFAR\endcsname{\reviewed{\text{--}}}
\expandafter\def\csname GW250917_132154_MBTAFAR\endcsname{\reviewed{\ensuremath{0.020}}}
\expandafter\def\csname GW250926_021111_MBTAFAR\endcsname{\reviewed{\ensuremath{28}}}
\expandafter\def\csname GW250927_152448_MBTAFAR\endcsname{\reviewed{\text{--}}}
\expandafter\def\csname GW250927_173041_MBTAFAR\endcsname{\reviewed{\ensuremath{21}}}
\expandafter\def\csname GW250929_002732_MBTAFAR\endcsname{\reviewed{\ensuremath{16}}}
\expandafter\def\csname GW250929_024108_MBTAFAR\endcsname{\reviewed{\ensuremath{17}}}
\expandafter\def\csname GW251006_233717_MBTAFAR\endcsname{\reviewed{\ensuremath{< \ensuremath{1.0 \times 10^{-5}}}}}
\expandafter\def\csname GW251007_073016_MBTAFAR\endcsname{\reviewed{\ensuremath{2.0}}}
\expandafter\def\csname GW251013_024414_MBTAFAR\endcsname{\reviewed{\ensuremath{0.054}}}
\expandafter\def\csname GW251014_113323_MBTAFAR\endcsname{\reviewed{\ensuremath{< \ensuremath{1.0 \times 10^{-5}}}}}
\expandafter\def\csname GW251016_125505_MBTAFAR\endcsname{\reviewed{\text{--}}}
\expandafter\def\csname GW251018_152547_MBTAFAR\endcsname{\reviewed{\ensuremath{0.0095}}}
\expandafter\def\csname GW251021_032215_MBTAFAR\endcsname{\reviewed{\ensuremath{0.12}}}
\expandafter\def\csname GW251026_211605_MBTAFAR\endcsname{\reviewed{\ensuremath{< \ensuremath{1.0 \times 10^{-5}}}}}
\expandafter\def\csname GW251031_185915_MBTAFAR\endcsname{\reviewed{\ensuremath{0.010}}}
\expandafter\def\csname GW251103_220526_MBTAFAR\endcsname{\reviewed{\ensuremath{0.96}}}
\expandafter\def\csname GW251105_125919_MBTAFAR\endcsname{\reviewed{\ensuremath{1.1 \times 10^{-4}}}}
\expandafter\def\csname GW251108_103243_MBTAFAR\endcsname{\reviewed{\ensuremath{0.0025}}}
\expandafter\def\csname GW251108_173726_MBTAFAR\endcsname{\reviewed{\text{--}}}
\expandafter\def\csname GW251108_191328_MBTAFAR\endcsname{\reviewed{\ensuremath{0.012}}}
\expandafter\def\csname GW251110_054357_MBTAFAR\endcsname{\reviewed{\ensuremath{46}}}
\expandafter\def\csname GW251116_232221_MBTAFAR\endcsname{\reviewed{\ensuremath{< \ensuremath{1.0 \times 10^{-5}}}}}
\expandafter\def\csname GW251117_213833_MBTAFAR\endcsname{\reviewed{\ensuremath{< \ensuremath{1.0 \times 10^{-5}}}}}
\newcommand{\MBTAFAR}[1]{\csname #1_MBTAFAR\endcsname}

\expandafter\def\csname GW250129_035022_MBTAIFAR\endcsname{\reviewed{\text{--}}}
\expandafter\def\csname GW250129_170803_MBTAIFAR\endcsname{\reviewed{\text{--}}}
\expandafter\def\csname GW250131_031041_MBTAIFAR\endcsname{\reviewed{\text{--}}}
\expandafter\def\csname GW250202_184902_MBTAIFAR\endcsname{\reviewed{\ensuremath{0.043}}}
\expandafter\def\csname GW250204_052240_MBTAIFAR\endcsname{\reviewed{\ensuremath{0.15}}}
\expandafter\def\csname GW250204_055259_MBTAIFAR\endcsname{\reviewed{\ensuremath{1.0 \times 10^{5}}}}
\expandafter\def\csname GW250205_103541_MBTAIFAR\endcsname{\reviewed{\ensuremath{1.0 \times 10^{5}}}}
\expandafter\def\csname GW250205_215215_MBTAIFAR\endcsname{\reviewed{\ensuremath{0.21}}}
\expandafter\def\csname GW250206_212530_MBTAIFAR\endcsname{\reviewed{\ensuremath{0.37}}}
\expandafter\def\csname GW250207_115645_MBTAIFAR\endcsname{\reviewed{\ensuremath{1.0 \times 10^{5}}}}
\expandafter\def\csname GW250207_160944_MBTAIFAR\endcsname{\reviewed{\ensuremath{0.081}}}
\expandafter\def\csname GW250208_035106_MBTAIFAR\endcsname{\reviewed{\ensuremath{0.11}}}
\expandafter\def\csname GW250208_112702_MBTAIFAR\endcsname{\reviewed{\ensuremath{0.17}}}
\expandafter\def\csname GW250209_211438_MBTAIFAR\endcsname{\reviewed{\ensuremath{0.033}}}
\expandafter\def\csname GW250210_123213_MBTAIFAR\endcsname{\reviewed{\text{--}}}
\expandafter\def\csname GW250211_022546_MBTAIFAR\endcsname{\reviewed{\ensuremath{1.0 \times 10^{5}}}}
\expandafter\def\csname GW250211_043543_MBTAIFAR\endcsname{\reviewed{\ensuremath{0.090}}}
\expandafter\def\csname GW250213_151127_MBTAIFAR\endcsname{\reviewed{\ensuremath{2.5 \times 10^{3}}}}
\expandafter\def\csname GW250226_224838_MBTAIFAR\endcsname{\reviewed{\ensuremath{55}}}
\expandafter\def\csname GW250227_001245_MBTAIFAR\endcsname{\reviewed{\ensuremath{81}}}
\expandafter\def\csname GW250228_013839_MBTAIFAR\endcsname{\reviewed{\text{--}}}
\expandafter\def\csname GW250304_014131_MBTAIFAR\endcsname{\reviewed{\ensuremath{2.5}}}
\expandafter\def\csname GW250304_062245_MBTAIFAR\endcsname{\reviewed{\ensuremath{1.3}}}
\expandafter\def\csname GW250313_022623_MBTAIFAR\endcsname{\reviewed{\text{--}}}
\expandafter\def\csname GW250315_015805_MBTAIFAR\endcsname{\reviewed{\text{--}}}
\expandafter\def\csname GW250319_062536_MBTAIFAR\endcsname{\reviewed{\ensuremath{0.29}}}
\expandafter\def\csname GW250319_125814_MBTAIFAR\endcsname{\reviewed{\ensuremath{0.0069}}}
\expandafter\def\csname GW250321_024326_MBTAIFAR\endcsname{\reviewed{\ensuremath{0.0023}}}
\expandafter\def\csname GW250326_015406_MBTAIFAR\endcsname{\reviewed{\ensuremath{8.5}}}
\expandafter\def\csname GW250327_015331_MBTAIFAR\endcsname{\reviewed{\ensuremath{3.0}}}
\expandafter\def\csname GW250328_054027_MBTAIFAR\endcsname{\reviewed{\ensuremath{1.0 \times 10^{5}}}}
\expandafter\def\csname GW250331_013448_MBTAIFAR\endcsname{\reviewed{\ensuremath{1.0 \times 10^{5}}}}
\expandafter\def\csname GW250619_203353_MBTAIFAR\endcsname{\reviewed{\text{--}}}
\expandafter\def\csname GW250628_182319_MBTAIFAR\endcsname{\reviewed{\ensuremath{1.0 \times 10^{5}}}}
\expandafter\def\csname GW250629_055036_MBTAIFAR\endcsname{\reviewed{\ensuremath{2.5}}}
\expandafter\def\csname GW250629_121304_MBTAIFAR\endcsname{\reviewed{\ensuremath{3.5}}}
\expandafter\def\csname GW250701_203440_MBTAIFAR\endcsname{\reviewed{\ensuremath{1.0 \times 10^{5}}}}
\expandafter\def\csname GW250701_231746_MBTAIFAR\endcsname{\reviewed{\ensuremath{1.0 \times 10^{5}}}}
\expandafter\def\csname GW250702_133200_MBTAIFAR\endcsname{\reviewed{\ensuremath{0.16}}}
\expandafter\def\csname GW250704_043048_MBTAIFAR\endcsname{\reviewed{\ensuremath{1.0 \times 10^{5}}}}
\expandafter\def\csname GW250704_132820_MBTAIFAR\endcsname{\reviewed{\ensuremath{0.30}}}
\expandafter\def\csname GW250705_162956_MBTAIFAR\endcsname{\reviewed{\ensuremath{9.0 \times 10^{3}}}}
\expandafter\def\csname GW250711_032725_MBTAIFAR\endcsname{\reviewed{\ensuremath{1.9}}}
\expandafter\def\csname GW250711_064646_MBTAIFAR\endcsname{\reviewed{\text{--}}}
\expandafter\def\csname GW250712_142532_MBTAIFAR\endcsname{\reviewed{\ensuremath{3.3 \times 10^{4}}}}
\expandafter\def\csname GW250717_090104_MBTAIFAR\endcsname{\reviewed{\ensuremath{0.053}}}
\expandafter\def\csname GW250725_040944_MBTAIFAR\endcsname{\reviewed{\ensuremath{1.0 \times 10^{5}}}}
\expandafter\def\csname GW250725_042050_MBTAIFAR\endcsname{\reviewed{\ensuremath{4.1}}}
\expandafter\def\csname GW250726_082815_MBTAIFAR\endcsname{\reviewed{\ensuremath{220}}}
\expandafter\def\csname GW250727_180329_MBTAIFAR\endcsname{\reviewed{\ensuremath{1.0 \times 10^{5}}}}
\expandafter\def\csname GW250727_200148_MBTAIFAR\endcsname{\reviewed{\ensuremath{150}}}
\expandafter\def\csname GW250727_220426_MBTAIFAR\endcsname{\reviewed{\ensuremath{0.23}}}
\expandafter\def\csname GW250802_202512_MBTAIFAR\endcsname{\reviewed{\ensuremath{0.29}}}
\expandafter\def\csname GW250802_223937_MBTAIFAR\endcsname{\reviewed{\ensuremath{0.022}}}
\expandafter\def\csname GW250804_005531_MBTAIFAR\endcsname{\reviewed{\text{--}}}
\expandafter\def\csname GW250805_134908_MBTAIFAR\endcsname{\reviewed{\ensuremath{0.61}}}
\expandafter\def\csname GW250806_074831_MBTAIFAR\endcsname{\reviewed{\text{--}}}
\expandafter\def\csname GW250810_024336_MBTAIFAR\endcsname{\reviewed{\ensuremath{0.036}}}
\expandafter\def\csname GW250810_091103_MBTAIFAR\endcsname{\reviewed{\text{--}}}
\expandafter\def\csname GW250810_142357_MBTAIFAR\endcsname{\reviewed{\ensuremath{1.7}}}
\expandafter\def\csname GW250813_021200_MBTAIFAR\endcsname{\reviewed{\ensuremath{2.3 \times 10^{4}}}}
\expandafter\def\csname GW250815_155141_MBTAIFAR\endcsname{\reviewed{\text{--}}}
\expandafter\def\csname GW250816_090243_MBTAIFAR\endcsname{\reviewed{\text{--}}}
\expandafter\def\csname GW250818_020858_MBTAIFAR\endcsname{\reviewed{\ensuremath{1.0 \times 10^{5}}}}
\expandafter\def\csname GW250827_012757_MBTAIFAR\endcsname{\reviewed{\ensuremath{210}}}
\expandafter\def\csname GW250827_224940_MBTAIFAR\endcsname{\reviewed{\ensuremath{3.8 \times 10^{4}}}}
\expandafter\def\csname GW250830_032709_MBTAIFAR\endcsname{\reviewed{\ensuremath{0.81}}}
\expandafter\def\csname GW250830_102418_MBTAIFAR\endcsname{\reviewed{\ensuremath{1.0 \times 10^{5}}}}
\expandafter\def\csname GW250901_185941_MBTAIFAR\endcsname{\reviewed{\ensuremath{0.49}}}
\expandafter\def\csname GW250903_191818_MBTAIFAR\endcsname{\reviewed{\ensuremath{0.0090}}}
\expandafter\def\csname GW250904_033307_MBTAIFAR\endcsname{\reviewed{\ensuremath{15}}}
\expandafter\def\csname GW250904_102208_MBTAIFAR\endcsname{\reviewed{\ensuremath{1.6 \times 10^{3}}}}
\expandafter\def\csname GW250904_134952_MBTAIFAR\endcsname{\reviewed{\ensuremath{140}}}
\expandafter\def\csname GW250906_122359_MBTAIFAR\endcsname{\reviewed{\ensuremath{1.0 \times 10^{5}}}}
\expandafter\def\csname GW250908_143428_MBTAIFAR\endcsname{\reviewed{\ensuremath{0.0040}}}
\expandafter\def\csname GW250911_074639_MBTAIFAR\endcsname{\reviewed{\ensuremath{1.0 \times 10^{5}}}}
\expandafter\def\csname GW250912_064008_MBTAIFAR\endcsname{\reviewed{\ensuremath{0.28}}}
\expandafter\def\csname GW250912_200417_MBTAIFAR\endcsname{\reviewed{\text{--}}}
\expandafter\def\csname GW250917_132154_MBTAIFAR\endcsname{\reviewed{\ensuremath{51}}}
\expandafter\def\csname GW250926_021111_MBTAIFAR\endcsname{\reviewed{\ensuremath{0.036}}}
\expandafter\def\csname GW250927_152448_MBTAIFAR\endcsname{\reviewed{\text{--}}}
\expandafter\def\csname GW250927_173041_MBTAIFAR\endcsname{\reviewed{\ensuremath{0.047}}}
\expandafter\def\csname GW250929_002732_MBTAIFAR\endcsname{\reviewed{\ensuremath{0.061}}}
\expandafter\def\csname GW250929_024108_MBTAIFAR\endcsname{\reviewed{\ensuremath{0.059}}}
\expandafter\def\csname GW251006_233717_MBTAIFAR\endcsname{\reviewed{\ensuremath{1.0 \times 10^{5}}}}
\expandafter\def\csname GW251007_073016_MBTAIFAR\endcsname{\reviewed{\ensuremath{0.51}}}
\expandafter\def\csname GW251013_024414_MBTAIFAR\endcsname{\reviewed{\ensuremath{18}}}
\expandafter\def\csname GW251014_113323_MBTAIFAR\endcsname{\reviewed{\ensuremath{1.0 \times 10^{5}}}}
\expandafter\def\csname GW251016_125505_MBTAIFAR\endcsname{\reviewed{\text{--}}}
\expandafter\def\csname GW251018_152547_MBTAIFAR\endcsname{\reviewed{\ensuremath{110}}}
\expandafter\def\csname GW251021_032215_MBTAIFAR\endcsname{\reviewed{\ensuremath{8.1}}}
\expandafter\def\csname GW251026_211605_MBTAIFAR\endcsname{\reviewed{\ensuremath{1.0 \times 10^{5}}}}
\expandafter\def\csname GW251031_185915_MBTAIFAR\endcsname{\reviewed{\ensuremath{98}}}
\expandafter\def\csname GW251103_220526_MBTAIFAR\endcsname{\reviewed{\ensuremath{1.0}}}
\expandafter\def\csname GW251105_125919_MBTAIFAR\endcsname{\reviewed{\ensuremath{8.9 \times 10^{3}}}}
\expandafter\def\csname GW251108_103243_MBTAIFAR\endcsname{\reviewed{\ensuremath{390}}}
\expandafter\def\csname GW251108_173726_MBTAIFAR\endcsname{\reviewed{\text{--}}}
\expandafter\def\csname GW251108_191328_MBTAIFAR\endcsname{\reviewed{\ensuremath{86}}}
\expandafter\def\csname GW251110_054357_MBTAIFAR\endcsname{\reviewed{\ensuremath{0.022}}}
\expandafter\def\csname GW251116_232221_MBTAIFAR\endcsname{\reviewed{\ensuremath{1.0 \times 10^{5}}}}
\expandafter\def\csname GW251117_213833_MBTAIFAR\endcsname{\reviewed{\ensuremath{1.0 \times 10^{5}}}}

\expandafter\def\csname GW250129_035022_MBTASNR\endcsname{\reviewed{\text{--}}}
\expandafter\def\csname GW250129_170803_MBTASNR\endcsname{\reviewed{\text{--}}}
\expandafter\def\csname GW250131_031041_MBTASNR\endcsname{\reviewed{\text{--}}}
\expandafter\def\csname GW250202_184902_MBTASNR\endcsname{\reviewed{\ensuremath{8.1}}}
\expandafter\def\csname GW250204_052240_MBTASNR\endcsname{\reviewed{\ensuremath{8.6}}}
\expandafter\def\csname GW250204_055259_MBTASNR\endcsname{\reviewed{\ensuremath{11.8}}}
\expandafter\def\csname GW250205_103541_MBTASNR\endcsname{\reviewed{\ensuremath{12.5}}}
\expandafter\def\csname GW250205_215215_MBTASNR\endcsname{\reviewed{\ensuremath{9.2}}}
\expandafter\def\csname GW250206_212530_MBTASNR\endcsname{\reviewed{\ensuremath{9.9}}}
\expandafter\def\csname GW250207_115645_MBTASNR\endcsname{\reviewed{\ensuremath{48.3}}}
\expandafter\def\csname GW250207_160944_MBTASNR\endcsname{\reviewed{\ensuremath{9.4}}}
\expandafter\def\csname GW250208_035106_MBTASNR\endcsname{\reviewed{\ensuremath{9.8}}}
\expandafter\def\csname GW250208_112702_MBTASNR\endcsname{\reviewed{\ensuremath{9.5}}}
\expandafter\def\csname GW250209_211438_MBTASNR\endcsname{\reviewed{\ensuremath{8.0}}}
\expandafter\def\csname GW250210_123213_MBTASNR\endcsname{\reviewed{\text{--}}}
\expandafter\def\csname GW250211_022546_MBTASNR\endcsname{\reviewed{\ensuremath{11.8}}}
\expandafter\def\csname GW250211_043543_MBTASNR\endcsname{\reviewed{\ensuremath{9.5}}}
\expandafter\def\csname GW250213_151127_MBTASNR\endcsname{\reviewed{\ensuremath{10.5}}}
\expandafter\def\csname GW250226_224838_MBTASNR\endcsname{\reviewed{\ensuremath{10.7}}}
\expandafter\def\csname GW250227_001245_MBTASNR\endcsname{\reviewed{\ensuremath{11.4}}}
\expandafter\def\csname GW250228_013839_MBTASNR\endcsname{\reviewed{\text{--}}}
\expandafter\def\csname GW250304_014131_MBTASNR\endcsname{\reviewed{\ensuremath{9.1}}}
\expandafter\def\csname GW250304_062245_MBTASNR\endcsname{\reviewed{\ensuremath{9.5}}}
\expandafter\def\csname GW250313_022623_MBTASNR\endcsname{\reviewed{\text{--}}}
\expandafter\def\csname GW250315_015805_MBTASNR\endcsname{\reviewed{\text{--}}}
\expandafter\def\csname GW250319_062536_MBTASNR\endcsname{\reviewed{\ensuremath{9.3}}}
\expandafter\def\csname GW250319_125814_MBTASNR\endcsname{\reviewed{\ensuremath{8.6}}}
\expandafter\def\csname GW250321_024326_MBTASNR\endcsname{\reviewed{\ensuremath{8.7}}}
\expandafter\def\csname GW250326_015406_MBTASNR\endcsname{\reviewed{\ensuremath{9.7}}}
\expandafter\def\csname GW250327_015331_MBTASNR\endcsname{\reviewed{\ensuremath{9.2}}}
\expandafter\def\csname GW250328_054027_MBTASNR\endcsname{\reviewed{\ensuremath{24.8}}}
\expandafter\def\csname GW250331_013448_MBTASNR\endcsname{\reviewed{\ensuremath{24.0}}}
\expandafter\def\csname GW250619_203353_MBTASNR\endcsname{\reviewed{\text{--}}}
\expandafter\def\csname GW250628_182319_MBTASNR\endcsname{\reviewed{\ensuremath{13.0}}}
\expandafter\def\csname GW250629_055036_MBTASNR\endcsname{\reviewed{\ensuremath{9.8}}}
\expandafter\def\csname GW250629_121304_MBTASNR\endcsname{\reviewed{\ensuremath{10.3}}}
\expandafter\def\csname GW250701_203440_MBTASNR\endcsname{\reviewed{\ensuremath{18.0}}}
\expandafter\def\csname GW250701_231746_MBTASNR\endcsname{\reviewed{\ensuremath{25.3}}}
\expandafter\def\csname GW250702_133200_MBTASNR\endcsname{\reviewed{\ensuremath{9.0}}}
\expandafter\def\csname GW250704_043048_MBTASNR\endcsname{\reviewed{\ensuremath{14.3}}}
\expandafter\def\csname GW250704_132820_MBTASNR\endcsname{\reviewed{\ensuremath{7.8}}}
\expandafter\def\csname GW250705_162956_MBTASNR\endcsname{\reviewed{\ensuremath{10.4}}}
\expandafter\def\csname GW250711_032725_MBTASNR\endcsname{\reviewed{\ensuremath{9.4}}}
\expandafter\def\csname GW250711_064646_MBTASNR\endcsname{\reviewed{\text{--}}}
\expandafter\def\csname GW250712_142532_MBTASNR\endcsname{\reviewed{\ensuremath{10.9}}}
\expandafter\def\csname GW250717_090104_MBTASNR\endcsname{\reviewed{\ensuremath{8.3}}}
\expandafter\def\csname GW250725_040944_MBTASNR\endcsname{\reviewed{\ensuremath{11.6}}}
\expandafter\def\csname GW250725_042050_MBTASNR\endcsname{\reviewed{\ensuremath{9.4}}}
\expandafter\def\csname GW250726_082815_MBTASNR\endcsname{\reviewed{\ensuremath{12.2}}}
\expandafter\def\csname GW250727_180329_MBTASNR\endcsname{\reviewed{\ensuremath{15.6}}}
\expandafter\def\csname GW250727_200148_MBTASNR\endcsname{\reviewed{\ensuremath{12.8}}}
\expandafter\def\csname GW250727_220426_MBTASNR\endcsname{\reviewed{\ensuremath{9.1}}}
\expandafter\def\csname GW250802_202512_MBTASNR\endcsname{\reviewed{\ensuremath{9.0}}}
\expandafter\def\csname GW250802_223937_MBTASNR\endcsname{\reviewed{\ensuremath{7.8}}}
\expandafter\def\csname GW250804_005531_MBTASNR\endcsname{\reviewed{\text{--}}}
\expandafter\def\csname GW250805_134908_MBTASNR\endcsname{\reviewed{\ensuremath{9.7}}}
\expandafter\def\csname GW250806_074831_MBTASNR\endcsname{\reviewed{\text{--}}}
\expandafter\def\csname GW250810_024336_MBTASNR\endcsname{\reviewed{\ensuremath{8.4}}}
\expandafter\def\csname GW250810_091103_MBTASNR\endcsname{\reviewed{\text{--}}}
\expandafter\def\csname GW250810_142357_MBTASNR\endcsname{\reviewed{\ensuremath{12.6}}}
\expandafter\def\csname GW250813_021200_MBTASNR\endcsname{\reviewed{\ensuremath{21.8}}}
\expandafter\def\csname GW250815_155141_MBTASNR\endcsname{\reviewed{\text{--}}}
\expandafter\def\csname GW250816_090243_MBTASNR\endcsname{\reviewed{\text{--}}}
\expandafter\def\csname GW250818_020858_MBTASNR\endcsname{\reviewed{\ensuremath{11.5}}}
\expandafter\def\csname GW250827_012757_MBTASNR\endcsname{\reviewed{\ensuremath{12.1}}}
\expandafter\def\csname GW250827_224940_MBTASNR\endcsname{\reviewed{\ensuremath{11.1}}}
\expandafter\def\csname GW250830_032709_MBTASNR\endcsname{\reviewed{\ensuremath{11.1}}}
\expandafter\def\csname GW250830_102418_MBTASNR\endcsname{\reviewed{\ensuremath{20.2}}}
\expandafter\def\csname GW250901_185941_MBTASNR\endcsname{\reviewed{\ensuremath{9.9}}}
\expandafter\def\csname GW250903_191818_MBTASNR\endcsname{\reviewed{\ensuremath{8.7}}}
\expandafter\def\csname GW250904_033307_MBTASNR\endcsname{\reviewed{\ensuremath{10.7}}}
\expandafter\def\csname GW250904_102208_MBTASNR\endcsname{\reviewed{\ensuremath{13.2}}}
\expandafter\def\csname GW250904_134952_MBTASNR\endcsname{\reviewed{\ensuremath{11.5}}}
\expandafter\def\csname GW250906_122359_MBTASNR\endcsname{\reviewed{\ensuremath{12.1}}}
\expandafter\def\csname GW250908_143428_MBTASNR\endcsname{\reviewed{\ensuremath{10.3}}}
\expandafter\def\csname GW250911_074639_MBTASNR\endcsname{\reviewed{\ensuremath{11.1}}}
\expandafter\def\csname GW250912_064008_MBTASNR\endcsname{\reviewed{\ensuremath{12.2}}}
\expandafter\def\csname GW250912_200417_MBTASNR\endcsname{\reviewed{\text{--}}}
\expandafter\def\csname GW250917_132154_MBTASNR\endcsname{\reviewed{\ensuremath{13.8}}}
\expandafter\def\csname GW250926_021111_MBTASNR\endcsname{\reviewed{\ensuremath{8.6}}}
\expandafter\def\csname GW250927_152448_MBTASNR\endcsname{\reviewed{\text{--}}}
\expandafter\def\csname GW250927_173041_MBTASNR\endcsname{\reviewed{\ensuremath{9.3}}}
\expandafter\def\csname GW250929_002732_MBTASNR\endcsname{\reviewed{\ensuremath{8.5}}}
\expandafter\def\csname GW250929_024108_MBTASNR\endcsname{\reviewed{\ensuremath{8.1}}}
\expandafter\def\csname GW251006_233717_MBTASNR\endcsname{\reviewed{\ensuremath{13.0}}}
\expandafter\def\csname GW251007_073016_MBTASNR\endcsname{\reviewed{\ensuremath{9.1}}}
\expandafter\def\csname GW251013_024414_MBTASNR\endcsname{\reviewed{\ensuremath{11.3}}}
\expandafter\def\csname GW251014_113323_MBTASNR\endcsname{\reviewed{\ensuremath{22.1}}}
\expandafter\def\csname GW251016_125505_MBTASNR\endcsname{\reviewed{\text{--}}}
\expandafter\def\csname GW251018_152547_MBTASNR\endcsname{\reviewed{\ensuremath{12.1}}}
\expandafter\def\csname GW251021_032215_MBTASNR\endcsname{\reviewed{\ensuremath{10.6}}}
\expandafter\def\csname GW251026_211605_MBTASNR\endcsname{\reviewed{\ensuremath{11.6}}}
\expandafter\def\csname GW251031_185915_MBTASNR\endcsname{\reviewed{\ensuremath{13.4}}}
\expandafter\def\csname GW251103_220526_MBTASNR\endcsname{\reviewed{\ensuremath{10.1}}}
\expandafter\def\csname GW251105_125919_MBTASNR\endcsname{\reviewed{\ensuremath{12.0}}}
\expandafter\def\csname GW251108_103243_MBTASNR\endcsname{\reviewed{\ensuremath{12.3}}}
\expandafter\def\csname GW251108_173726_MBTASNR\endcsname{\reviewed{\text{--}}}
\expandafter\def\csname GW251108_191328_MBTASNR\endcsname{\reviewed{\ensuremath{10.0}}}
\expandafter\def\csname GW251110_054357_MBTASNR\endcsname{\reviewed{\ensuremath{8.9}}}
\expandafter\def\csname GW251116_232221_MBTASNR\endcsname{\reviewed{\ensuremath{18.6}}}
\expandafter\def\csname GW251117_213833_MBTASNR\endcsname{\reviewed{\ensuremath{12.8}}}
\newcommand{\MBTASNR}[1]{\csname #1_MBTASNR\endcsname}

\expandafter\def\csname GW250129_035022_MBTALIVINGSTONSNR\endcsname{\reviewed{\text{--}}}
\expandafter\def\csname GW250129_170803_MBTALIVINGSTONSNR\endcsname{\reviewed{\text{--}}}
\expandafter\def\csname GW250131_031041_MBTALIVINGSTONSNR\endcsname{\reviewed{\text{--}}}
\expandafter\def\csname GW250202_184902_MBTALIVINGSTONSNR\endcsname{\reviewed{\ensuremath{6.2}}}
\expandafter\def\csname GW250204_052240_MBTALIVINGSTONSNR\endcsname{\reviewed{\ensuremath{6.9}}}
\expandafter\def\csname GW250204_055259_MBTALIVINGSTONSNR\endcsname{\reviewed{\ensuremath{7.9}}}
\expandafter\def\csname GW250205_103541_MBTALIVINGSTONSNR\endcsname{\reviewed{\ensuremath{9.1}}}
\expandafter\def\csname GW250205_215215_MBTALIVINGSTONSNR\endcsname{\reviewed{\ensuremath{6.3}}}
\expandafter\def\csname GW250206_212530_MBTALIVINGSTONSNR\endcsname{\reviewed{\ensuremath{8.1}}}
\expandafter\def\csname GW250207_115645_MBTALIVINGSTONSNR\endcsname{\reviewed{\ensuremath{48.1}}}
\expandafter\def\csname GW250207_160944_MBTALIVINGSTONSNR\endcsname{\reviewed{\ensuremath{5.0}}}
\expandafter\def\csname GW250208_035106_MBTALIVINGSTONSNR\endcsname{\reviewed{\ensuremath{6.2}}}
\expandafter\def\csname GW250208_112702_MBTALIVINGSTONSNR\endcsname{\reviewed{\ensuremath{7.6}}}
\expandafter\def\csname GW250209_211438_MBTALIVINGSTONSNR\endcsname{\reviewed{\ensuremath{5.1}}}
\expandafter\def\csname GW250210_123213_MBTALIVINGSTONSNR\endcsname{\reviewed{\text{--}}}
\expandafter\def\csname GW250211_022546_MBTALIVINGSTONSNR\endcsname{\reviewed{\ensuremath{10.1}}}
\expandafter\def\csname GW250211_043543_MBTALIVINGSTONSNR\endcsname{\reviewed{\ensuremath{7.4}}}
\expandafter\def\csname GW250213_151127_MBTALIVINGSTONSNR\endcsname{\reviewed{\ensuremath{6.5}}}
\expandafter\def\csname GW250226_224838_MBTALIVINGSTONSNR\endcsname{\reviewed{\ensuremath{6.3}}}
\expandafter\def\csname GW250227_001245_MBTALIVINGSTONSNR\endcsname{\reviewed{\ensuremath{10.7}}}
\expandafter\def\csname GW250228_013839_MBTALIVINGSTONSNR\endcsname{\reviewed{\text{--}}}
\expandafter\def\csname GW250304_014131_MBTALIVINGSTONSNR\endcsname{\reviewed{\ensuremath{6.5}}}
\expandafter\def\csname GW250304_062245_MBTALIVINGSTONSNR\endcsname{\reviewed{\ensuremath{7.2}}}
\expandafter\def\csname GW250313_022623_MBTALIVINGSTONSNR\endcsname{\reviewed{\text{--}}}
\expandafter\def\csname GW250315_015805_MBTALIVINGSTONSNR\endcsname{\reviewed{\text{--}}}
\expandafter\def\csname GW250319_062536_MBTALIVINGSTONSNR\endcsname{\reviewed{\ensuremath{6.0}}}
\expandafter\def\csname GW250319_125814_MBTALIVINGSTONSNR\endcsname{\reviewed{\ensuremath{5.6}}}
\expandafter\def\csname GW250321_024326_MBTALIVINGSTONSNR\endcsname{\reviewed{\ensuremath{7.1}}}
\expandafter\def\csname GW250326_015406_MBTALIVINGSTONSNR\endcsname{\reviewed{\ensuremath{7.8}}}
\expandafter\def\csname GW250327_015331_MBTALIVINGSTONSNR\endcsname{\reviewed{\ensuremath{6.2}}}
\expandafter\def\csname GW250328_054027_MBTALIVINGSTONSNR\endcsname{\reviewed{\ensuremath{18.2}}}
\expandafter\def\csname GW250331_013448_MBTALIVINGSTONSNR\endcsname{\reviewed{\ensuremath{7.8}}}
\expandafter\def\csname GW250619_203353_MBTALIVINGSTONSNR\endcsname{\reviewed{\text{--}}}
\expandafter\def\csname GW250628_182319_MBTALIVINGSTONSNR\endcsname{\reviewed{\ensuremath{8.9}}}
\expandafter\def\csname GW250629_055036_MBTALIVINGSTONSNR\endcsname{\reviewed{\ensuremath{7.5}}}
\expandafter\def\csname GW250629_121304_MBTALIVINGSTONSNR\endcsname{\reviewed{\ensuremath{8.8}}}
\expandafter\def\csname GW250701_203440_MBTALIVINGSTONSNR\endcsname{\reviewed{\ensuremath{18.0}}}
\expandafter\def\csname GW250701_231746_MBTALIVINGSTONSNR\endcsname{\reviewed{\ensuremath{25.3}}}
\expandafter\def\csname GW250702_133200_MBTALIVINGSTONSNR\endcsname{\reviewed{\ensuremath{6.7}}}
\expandafter\def\csname GW250704_043048_MBTALIVINGSTONSNR\endcsname{\reviewed{\ensuremath{9.5}}}
\expandafter\def\csname GW250704_132820_MBTALIVINGSTONSNR\endcsname{\reviewed{\ensuremath{5.8}}}
\expandafter\def\csname GW250705_162956_MBTALIVINGSTONSNR\endcsname{\reviewed{\ensuremath{5.4}}}
\expandafter\def\csname GW250711_032725_MBTALIVINGSTONSNR\endcsname{\reviewed{\ensuremath{5.7}}}
\expandafter\def\csname GW250711_064646_MBTALIVINGSTONSNR\endcsname{\reviewed{\text{--}}}
\expandafter\def\csname GW250712_142532_MBTALIVINGSTONSNR\endcsname{\reviewed{\ensuremath{4.6}}}
\expandafter\def\csname GW250717_090104_MBTALIVINGSTONSNR\endcsname{\reviewed{\ensuremath{5.2}}}
\expandafter\def\csname GW250725_040944_MBTALIVINGSTONSNR\endcsname{\reviewed{\ensuremath{6.6}}}
\expandafter\def\csname GW250725_042050_MBTALIVINGSTONSNR\endcsname{\reviewed{\ensuremath{6.6}}}
\expandafter\def\csname GW250726_082815_MBTALIVINGSTONSNR\endcsname{\reviewed{\ensuremath{7.9}}}
\expandafter\def\csname GW250727_180329_MBTALIVINGSTONSNR\endcsname{\reviewed{\ensuremath{12.4}}}
\expandafter\def\csname GW250727_200148_MBTALIVINGSTONSNR\endcsname{\reviewed{\ensuremath{7.1}}}
\expandafter\def\csname GW250727_220426_MBTALIVINGSTONSNR\endcsname{\reviewed{\ensuremath{5.1}}}
\expandafter\def\csname GW250802_202512_MBTALIVINGSTONSNR\endcsname{\reviewed{\ensuremath{6.2}}}
\expandafter\def\csname GW250802_223937_MBTALIVINGSTONSNR\endcsname{\reviewed{\ensuremath{5.7}}}
\expandafter\def\csname GW250804_005531_MBTALIVINGSTONSNR\endcsname{\reviewed{\text{--}}}
\expandafter\def\csname GW250805_134908_MBTALIVINGSTONSNR\endcsname{\reviewed{\ensuremath{4.5}}}
\expandafter\def\csname GW250806_074831_MBTALIVINGSTONSNR\endcsname{\reviewed{\text{--}}}
\expandafter\def\csname GW250810_024336_MBTALIVINGSTONSNR\endcsname{\reviewed{\ensuremath{5.3}}}
\expandafter\def\csname GW250810_091103_MBTALIVINGSTONSNR\endcsname{\reviewed{\text{--}}}
\expandafter\def\csname GW250810_142357_MBTALIVINGSTONSNR\endcsname{\reviewed{\text{--}}}
\expandafter\def\csname GW250813_021200_MBTALIVINGSTONSNR\endcsname{\reviewed{\ensuremath{12.4}}}
\expandafter\def\csname GW250815_155141_MBTALIVINGSTONSNR\endcsname{\reviewed{\text{--}}}
\expandafter\def\csname GW250816_090243_MBTALIVINGSTONSNR\endcsname{\reviewed{\text{--}}}
\expandafter\def\csname GW250818_020858_MBTALIVINGSTONSNR\endcsname{\reviewed{\ensuremath{5.5}}}
\expandafter\def\csname GW250827_012757_MBTALIVINGSTONSNR\endcsname{\reviewed{\ensuremath{8.3}}}
\expandafter\def\csname GW250827_224940_MBTALIVINGSTONSNR\endcsname{\reviewed{\ensuremath{7.4}}}
\expandafter\def\csname GW250830_032709_MBTALIVINGSTONSNR\endcsname{\reviewed{\ensuremath{6.6}}}
\expandafter\def\csname GW250830_102418_MBTALIVINGSTONSNR\endcsname{\reviewed{\ensuremath{12.4}}}
\expandafter\def\csname GW250901_185941_MBTALIVINGSTONSNR\endcsname{\reviewed{\ensuremath{8.1}}}
\expandafter\def\csname GW250903_191818_MBTALIVINGSTONSNR\endcsname{\reviewed{\ensuremath{6.8}}}
\expandafter\def\csname GW250904_033307_MBTALIVINGSTONSNR\endcsname{\reviewed{\ensuremath{6.9}}}
\expandafter\def\csname GW250904_102208_MBTALIVINGSTONSNR\endcsname{\reviewed{\ensuremath{10.5}}}
\expandafter\def\csname GW250904_134952_MBTALIVINGSTONSNR\endcsname{\reviewed{\ensuremath{8.0}}}
\expandafter\def\csname GW250906_122359_MBTALIVINGSTONSNR\endcsname{\reviewed{\ensuremath{7.4}}}
\expandafter\def\csname GW250908_143428_MBTALIVINGSTONSNR\endcsname{\reviewed{\text{--}}}
\expandafter\def\csname GW250911_074639_MBTALIVINGSTONSNR\endcsname{\reviewed{\ensuremath{8.6}}}
\expandafter\def\csname GW250912_064008_MBTALIVINGSTONSNR\endcsname{\reviewed{\ensuremath{9.6}}}
\expandafter\def\csname GW250912_200417_MBTALIVINGSTONSNR\endcsname{\reviewed{\text{--}}}
\expandafter\def\csname GW250917_132154_MBTALIVINGSTONSNR\endcsname{\reviewed{\text{--}}}
\expandafter\def\csname GW250926_021111_MBTALIVINGSTONSNR\endcsname{\reviewed{\ensuremath{5.4}}}
\expandafter\def\csname GW250927_152448_MBTALIVINGSTONSNR\endcsname{\reviewed{\text{--}}}
\expandafter\def\csname GW250927_173041_MBTALIVINGSTONSNR\endcsname{\reviewed{\ensuremath{7.5}}}
\expandafter\def\csname GW250929_002732_MBTALIVINGSTONSNR\endcsname{\reviewed{\ensuremath{6.4}}}
\expandafter\def\csname GW250929_024108_MBTALIVINGSTONSNR\endcsname{\reviewed{\ensuremath{4.6}}}
\expandafter\def\csname GW251006_233717_MBTALIVINGSTONSNR\endcsname{\reviewed{\ensuremath{8.9}}}
\expandafter\def\csname GW251007_073016_MBTALIVINGSTONSNR\endcsname{\reviewed{\ensuremath{7.3}}}
\expandafter\def\csname GW251013_024414_MBTALIVINGSTONSNR\endcsname{\reviewed{\ensuremath{6.9}}}
\expandafter\def\csname GW251014_113323_MBTALIVINGSTONSNR\endcsname{\reviewed{\ensuremath{19.1}}}
\expandafter\def\csname GW251016_125505_MBTALIVINGSTONSNR\endcsname{\reviewed{\text{--}}}
\expandafter\def\csname GW251018_152547_MBTALIVINGSTONSNR\endcsname{\reviewed{\ensuremath{7.6}}}
\expandafter\def\csname GW251021_032215_MBTALIVINGSTONSNR\endcsname{\reviewed{\ensuremath{6.1}}}
\expandafter\def\csname GW251026_211605_MBTALIVINGSTONSNR\endcsname{\reviewed{\ensuremath{7.6}}}
\expandafter\def\csname GW251031_185915_MBTALIVINGSTONSNR\endcsname{\reviewed{\ensuremath{5.4}}}
\expandafter\def\csname GW251103_220526_MBTALIVINGSTONSNR\endcsname{\reviewed{\ensuremath{6.4}}}
\expandafter\def\csname GW251105_125919_MBTALIVINGSTONSNR\endcsname{\reviewed{\ensuremath{9.8}}}
\expandafter\def\csname GW251108_103243_MBTALIVINGSTONSNR\endcsname{\reviewed{\ensuremath{8.6}}}
\expandafter\def\csname GW251108_173726_MBTALIVINGSTONSNR\endcsname{\reviewed{\text{--}}}
\expandafter\def\csname GW251108_191328_MBTALIVINGSTONSNR\endcsname{\reviewed{\ensuremath{6.5}}}
\expandafter\def\csname GW251110_054357_MBTALIVINGSTONSNR\endcsname{\reviewed{\ensuremath{6.2}}}
\expandafter\def\csname GW251116_232221_MBTALIVINGSTONSNR\endcsname{\reviewed{\ensuremath{14.9}}}
\expandafter\def\csname GW251117_213833_MBTALIVINGSTONSNR\endcsname{\reviewed{\ensuremath{8.6}}}
\newcommand{\MBTALIVINGSTONSNR}[1]{\csname #1_MBTALIVINGSTONSNR\endcsname}

\expandafter\def\csname GW250129_035022_MBTAHANFORDSNR\endcsname{\reviewed{\text{--}}}
\expandafter\def\csname GW250129_170803_MBTAHANFORDSNR\endcsname{\reviewed{\text{--}}}
\expandafter\def\csname GW250131_031041_MBTAHANFORDSNR\endcsname{\reviewed{\text{--}}}
\expandafter\def\csname GW250202_184902_MBTAHANFORDSNR\endcsname{\reviewed{\ensuremath{5.3}}}
\expandafter\def\csname GW250204_052240_MBTAHANFORDSNR\endcsname{\reviewed{\ensuremath{4.7}}}
\expandafter\def\csname GW250204_055259_MBTAHANFORDSNR\endcsname{\reviewed{\ensuremath{8.0}}}
\expandafter\def\csname GW250205_103541_MBTAHANFORDSNR\endcsname{\reviewed{\ensuremath{8.2}}}
\expandafter\def\csname GW250205_215215_MBTAHANFORDSNR\endcsname{\reviewed{\ensuremath{6.8}}}
\expandafter\def\csname GW250206_212530_MBTAHANFORDSNR\endcsname{\reviewed{\ensuremath{5.8}}}
\expandafter\def\csname GW250207_115645_MBTAHANFORDSNR\endcsname{\reviewed{\text{--}}}
\expandafter\def\csname GW250207_160944_MBTAHANFORDSNR\endcsname{\reviewed{\ensuremath{7.6}}}
\expandafter\def\csname GW250208_035106_MBTAHANFORDSNR\endcsname{\reviewed{\ensuremath{6.9}}}
\expandafter\def\csname GW250208_112702_MBTAHANFORDSNR\endcsname{\reviewed{\ensuremath{5.4}}}
\expandafter\def\csname GW250209_211438_MBTAHANFORDSNR\endcsname{\reviewed{\ensuremath{5.9}}}
\expandafter\def\csname GW250210_123213_MBTAHANFORDSNR\endcsname{\reviewed{\text{--}}}
\expandafter\def\csname GW250211_022546_MBTAHANFORDSNR\endcsname{\reviewed{\ensuremath{5.4}}}
\expandafter\def\csname GW250211_043543_MBTAHANFORDSNR\endcsname{\reviewed{\ensuremath{5.2}}}
\expandafter\def\csname GW250213_151127_MBTAHANFORDSNR\endcsname{\reviewed{\ensuremath{7.8}}}
\expandafter\def\csname GW250226_224838_MBTAHANFORDSNR\endcsname{\reviewed{\ensuremath{8.7}}}
\expandafter\def\csname GW250227_001245_MBTAHANFORDSNR\endcsname{\reviewed{\ensuremath{3.3}}}
\expandafter\def\csname GW250228_013839_MBTAHANFORDSNR\endcsname{\reviewed{\text{--}}}
\expandafter\def\csname GW250304_014131_MBTAHANFORDSNR\endcsname{\reviewed{\ensuremath{5.8}}}
\expandafter\def\csname GW250304_062245_MBTAHANFORDSNR\endcsname{\reviewed{\ensuremath{5.8}}}
\expandafter\def\csname GW250313_022623_MBTAHANFORDSNR\endcsname{\reviewed{\text{--}}}
\expandafter\def\csname GW250315_015805_MBTAHANFORDSNR\endcsname{\reviewed{\text{--}}}
\expandafter\def\csname GW250319_062536_MBTAHANFORDSNR\endcsname{\reviewed{\ensuremath{6.9}}}
\expandafter\def\csname GW250319_125814_MBTAHANFORDSNR\endcsname{\reviewed{\ensuremath{5.6}}}
\expandafter\def\csname GW250321_024326_MBTAHANFORDSNR\endcsname{\reviewed{\ensuremath{4.6}}}
\expandafter\def\csname GW250326_015406_MBTAHANFORDSNR\endcsname{\reviewed{\ensuremath{5.4}}}
\expandafter\def\csname GW250327_015331_MBTAHANFORDSNR\endcsname{\reviewed{\ensuremath{6.4}}}
\expandafter\def\csname GW250328_054027_MBTAHANFORDSNR\endcsname{\reviewed{\ensuremath{16.7}}}
\expandafter\def\csname GW250331_013448_MBTAHANFORDSNR\endcsname{\reviewed{\ensuremath{22.6}}}
\expandafter\def\csname GW250619_203353_MBTAHANFORDSNR\endcsname{\reviewed{\text{--}}}
\expandafter\def\csname GW250628_182319_MBTAHANFORDSNR\endcsname{\reviewed{\ensuremath{9.2}}}
\expandafter\def\csname GW250629_055036_MBTAHANFORDSNR\endcsname{\reviewed{\ensuremath{6.1}}}
\expandafter\def\csname GW250629_121304_MBTAHANFORDSNR\endcsname{\reviewed{\ensuremath{5.4}}}
\expandafter\def\csname GW250701_203440_MBTAHANFORDSNR\endcsname{\reviewed{\text{--}}}
\expandafter\def\csname GW250701_231746_MBTAHANFORDSNR\endcsname{\reviewed{\text{--}}}
\expandafter\def\csname GW250702_133200_MBTAHANFORDSNR\endcsname{\reviewed{\ensuremath{6.1}}}
\expandafter\def\csname GW250704_043048_MBTAHANFORDSNR\endcsname{\reviewed{\ensuremath{10.1}}}
\expandafter\def\csname GW250704_132820_MBTAHANFORDSNR\endcsname{\reviewed{\ensuremath{4.8}}}
\expandafter\def\csname GW250705_162956_MBTAHANFORDSNR\endcsname{\reviewed{\ensuremath{8.7}}}
\expandafter\def\csname GW250711_032725_MBTAHANFORDSNR\endcsname{\reviewed{\ensuremath{7.0}}}
\expandafter\def\csname GW250711_064646_MBTAHANFORDSNR\endcsname{\reviewed{\text{--}}}
\expandafter\def\csname GW250712_142532_MBTAHANFORDSNR\endcsname{\reviewed{\ensuremath{9.4}}}
\expandafter\def\csname GW250717_090104_MBTAHANFORDSNR\endcsname{\reviewed{\ensuremath{6.5}}}
\expandafter\def\csname GW250725_040944_MBTAHANFORDSNR\endcsname{\reviewed{\ensuremath{2.7}}}
\expandafter\def\csname GW250725_042050_MBTAHANFORDSNR\endcsname{\reviewed{\ensuremath{6.2}}}
\expandafter\def\csname GW250726_082815_MBTAHANFORDSNR\endcsname{\reviewed{\ensuremath{8.4}}}
\expandafter\def\csname GW250727_180329_MBTAHANFORDSNR\endcsname{\reviewed{\ensuremath{9.1}}}
\expandafter\def\csname GW250727_200148_MBTAHANFORDSNR\endcsname{\reviewed{\ensuremath{6.4}}}
\expandafter\def\csname GW250727_220426_MBTAHANFORDSNR\endcsname{\reviewed{\ensuremath{7.0}}}
\expandafter\def\csname GW250802_202512_MBTAHANFORDSNR\endcsname{\reviewed{\ensuremath{6.5}}}
\expandafter\def\csname GW250802_223937_MBTAHANFORDSNR\endcsname{\reviewed{\ensuremath{5.0}}}
\expandafter\def\csname GW250804_005531_MBTAHANFORDSNR\endcsname{\reviewed{\text{--}}}
\expandafter\def\csname GW250805_134908_MBTAHANFORDSNR\endcsname{\reviewed{\ensuremath{8.5}}}
\expandafter\def\csname GW250806_074831_MBTAHANFORDSNR\endcsname{\reviewed{\text{--}}}
\expandafter\def\csname GW250810_024336_MBTAHANFORDSNR\endcsname{\reviewed{\ensuremath{5.8}}}
\expandafter\def\csname GW250810_091103_MBTAHANFORDSNR\endcsname{\reviewed{\text{--}}}
\expandafter\def\csname GW250810_142357_MBTAHANFORDSNR\endcsname{\reviewed{\ensuremath{11.9}}}
\expandafter\def\csname GW250813_021200_MBTAHANFORDSNR\endcsname{\reviewed{\ensuremath{17.1}}}
\expandafter\def\csname GW250815_155141_MBTAHANFORDSNR\endcsname{\reviewed{\text{--}}}
\expandafter\def\csname GW250816_090243_MBTAHANFORDSNR\endcsname{\reviewed{\text{--}}}
\expandafter\def\csname GW250818_020858_MBTAHANFORDSNR\endcsname{\reviewed{\ensuremath{9.8}}}
\expandafter\def\csname GW250827_012757_MBTAHANFORDSNR\endcsname{\reviewed{\ensuremath{8.6}}}
\expandafter\def\csname GW250827_224940_MBTAHANFORDSNR\endcsname{\reviewed{\ensuremath{8.2}}}
\expandafter\def\csname GW250830_032709_MBTAHANFORDSNR\endcsname{\reviewed{\ensuremath{8.9}}}
\expandafter\def\csname GW250830_102418_MBTAHANFORDSNR\endcsname{\reviewed{\ensuremath{14.3}}}
\expandafter\def\csname GW250901_185941_MBTAHANFORDSNR\endcsname{\reviewed{\ensuremath{5.4}}}
\expandafter\def\csname GW250903_191818_MBTAHANFORDSNR\endcsname{\reviewed{\ensuremath{4.7}}}
\expandafter\def\csname GW250904_033307_MBTAHANFORDSNR\endcsname{\reviewed{\ensuremath{7.8}}}
\expandafter\def\csname GW250904_102208_MBTAHANFORDSNR\endcsname{\reviewed{\ensuremath{7.5}}}
\expandafter\def\csname GW250904_134952_MBTAHANFORDSNR\endcsname{\reviewed{\ensuremath{8.3}}}
\expandafter\def\csname GW250906_122359_MBTAHANFORDSNR\endcsname{\reviewed{\ensuremath{9.0}}}
\expandafter\def\csname GW250908_143428_MBTAHANFORDSNR\endcsname{\reviewed{\ensuremath{9.7}}}
\expandafter\def\csname GW250911_074639_MBTAHANFORDSNR\endcsname{\reviewed{\ensuremath{7.0}}}
\expandafter\def\csname GW250912_064008_MBTAHANFORDSNR\endcsname{\reviewed{\text{--}}}
\expandafter\def\csname GW250912_200417_MBTAHANFORDSNR\endcsname{\reviewed{\text{--}}}
\expandafter\def\csname GW250917_132154_MBTAHANFORDSNR\endcsname{\reviewed{\ensuremath{13.5}}}
\expandafter\def\csname GW250926_021111_MBTAHANFORDSNR\endcsname{\reviewed{\ensuremath{5.7}}}
\expandafter\def\csname GW250927_152448_MBTAHANFORDSNR\endcsname{\reviewed{\text{--}}}
\expandafter\def\csname GW250927_173041_MBTAHANFORDSNR\endcsname{\reviewed{\ensuremath{4.4}}}
\expandafter\def\csname GW250929_002732_MBTAHANFORDSNR\endcsname{\reviewed{\ensuremath{5.3}}}
\expandafter\def\csname GW250929_024108_MBTAHANFORDSNR\endcsname{\reviewed{\ensuremath{6.7}}}
\expandafter\def\csname GW251006_233717_MBTAHANFORDSNR\endcsname{\reviewed{\ensuremath{8.6}}}
\expandafter\def\csname GW251007_073016_MBTAHANFORDSNR\endcsname{\reviewed{\ensuremath{5.4}}}
\expandafter\def\csname GW251013_024414_MBTAHANFORDSNR\endcsname{\reviewed{\ensuremath{8.7}}}
\expandafter\def\csname GW251014_113323_MBTAHANFORDSNR\endcsname{\reviewed{\ensuremath{11.1}}}
\expandafter\def\csname GW251016_125505_MBTAHANFORDSNR\endcsname{\reviewed{\text{--}}}
\expandafter\def\csname GW251018_152547_MBTAHANFORDSNR\endcsname{\reviewed{\ensuremath{9.2}}}
\expandafter\def\csname GW251021_032215_MBTAHANFORDSNR\endcsname{\reviewed{\ensuremath{8.7}}}
\expandafter\def\csname GW251026_211605_MBTAHANFORDSNR\endcsname{\reviewed{\ensuremath{8.7}}}
\expandafter\def\csname GW251031_185915_MBTAHANFORDSNR\endcsname{\reviewed{\ensuremath{12.0}}}
\expandafter\def\csname GW251103_220526_MBTAHANFORDSNR\endcsname{\reviewed{\ensuremath{7.5}}}
\expandafter\def\csname GW251105_125919_MBTAHANFORDSNR\endcsname{\reviewed{\ensuremath{6.8}}}
\expandafter\def\csname GW251108_103243_MBTAHANFORDSNR\endcsname{\reviewed{\ensuremath{8.3}}}
\expandafter\def\csname GW251108_173726_MBTAHANFORDSNR\endcsname{\reviewed{\text{--}}}
\expandafter\def\csname GW251108_191328_MBTAHANFORDSNR\endcsname{\reviewed{\ensuremath{7.4}}}
\expandafter\def\csname GW251110_054357_MBTAHANFORDSNR\endcsname{\reviewed{\ensuremath{6.0}}}
\expandafter\def\csname GW251116_232221_MBTAHANFORDSNR\endcsname{\reviewed{\ensuremath{11.1}}}
\expandafter\def\csname GW251117_213833_MBTAHANFORDSNR\endcsname{\reviewed{\ensuremath{9.5}}}
\newcommand{\MBTAHANFORDSNR}[1]{\csname #1_MBTAHANFORDSNR\endcsname}

\expandafter\def\csname GW250129_035022_MBTAVIRGOSNR\endcsname{\reviewed{\text{--}}}
\expandafter\def\csname GW250129_170803_MBTAVIRGOSNR\endcsname{\reviewed{\text{--}}}
\expandafter\def\csname GW250131_031041_MBTAVIRGOSNR\endcsname{\reviewed{\text{--}}}
\expandafter\def\csname GW250202_184902_MBTAVIRGOSNR\endcsname{\reviewed{\text{--}}}
\expandafter\def\csname GW250204_052240_MBTAVIRGOSNR\endcsname{\reviewed{\ensuremath{2.3}}}
\expandafter\def\csname GW250204_055259_MBTAVIRGOSNR\endcsname{\reviewed{\ensuremath{3.3}}}
\expandafter\def\csname GW250205_103541_MBTAVIRGOSNR\endcsname{\reviewed{\ensuremath{2.3}}}
\expandafter\def\csname GW250205_215215_MBTAVIRGOSNR\endcsname{\reviewed{\text{--}}}
\expandafter\def\csname GW250206_212530_MBTAVIRGOSNR\endcsname{\reviewed{\text{--}}}
\expandafter\def\csname GW250207_115645_MBTAVIRGOSNR\endcsname{\reviewed{\ensuremath{5.2}}}
\expandafter\def\csname GW250207_160944_MBTAVIRGOSNR\endcsname{\reviewed{\ensuremath{2.4}}}
\expandafter\def\csname GW250208_035106_MBTAVIRGOSNR\endcsname{\reviewed{\ensuremath{2.9}}}
\expandafter\def\csname GW250208_112702_MBTAVIRGOSNR\endcsname{\reviewed{\ensuremath{1.9}}}
\expandafter\def\csname GW250209_211438_MBTAVIRGOSNR\endcsname{\reviewed{\ensuremath{1.7}}}
\expandafter\def\csname GW250210_123213_MBTAVIRGOSNR\endcsname{\reviewed{\text{--}}}
\expandafter\def\csname GW250211_022546_MBTAVIRGOSNR\endcsname{\reviewed{\ensuremath{2.7}}}
\expandafter\def\csname GW250211_043543_MBTAVIRGOSNR\endcsname{\reviewed{\ensuremath{2.9}}}
\expandafter\def\csname GW250213_151127_MBTAVIRGOSNR\endcsname{\reviewed{\ensuremath{2.6}}}
\expandafter\def\csname GW250226_224838_MBTAVIRGOSNR\endcsname{\reviewed{\text{--}}}
\expandafter\def\csname GW250227_001245_MBTAVIRGOSNR\endcsname{\reviewed{\ensuremath{2.0}}}
\expandafter\def\csname GW250228_013839_MBTAVIRGOSNR\endcsname{\reviewed{\text{--}}}
\expandafter\def\csname GW250304_014131_MBTAVIRGOSNR\endcsname{\reviewed{\ensuremath{2.8}}}
\expandafter\def\csname GW250304_062245_MBTAVIRGOSNR\endcsname{\reviewed{\ensuremath{2.5}}}
\expandafter\def\csname GW250313_022623_MBTAVIRGOSNR\endcsname{\reviewed{\text{--}}}
\expandafter\def\csname GW250315_015805_MBTAVIRGOSNR\endcsname{\reviewed{\text{--}}}
\expandafter\def\csname GW250319_062536_MBTAVIRGOSNR\endcsname{\reviewed{\ensuremath{2.0}}}
\expandafter\def\csname GW250319_125814_MBTAVIRGOSNR\endcsname{\reviewed{\ensuremath{3.4}}}
\expandafter\def\csname GW250321_024326_MBTAVIRGOSNR\endcsname{\reviewed{\ensuremath{2.1}}}
\expandafter\def\csname GW250326_015406_MBTAVIRGOSNR\endcsname{\reviewed{\ensuremath{2.0}}}
\expandafter\def\csname GW250327_015331_MBTAVIRGOSNR\endcsname{\reviewed{\ensuremath{2.2}}}
\expandafter\def\csname GW250328_054027_MBTAVIRGOSNR\endcsname{\reviewed{\ensuremath{1.8}}}
\expandafter\def\csname GW250331_013448_MBTAVIRGOSNR\endcsname{\reviewed{\ensuremath{2.3}}}
\expandafter\def\csname GW250619_203353_MBTAVIRGOSNR\endcsname{\reviewed{\text{--}}}
\expandafter\def\csname GW250628_182319_MBTAVIRGOSNR\endcsname{\reviewed{\ensuremath{2.1}}}
\expandafter\def\csname GW250629_055036_MBTAVIRGOSNR\endcsname{\reviewed{\ensuremath{1.5}}}
\expandafter\def\csname GW250629_121304_MBTAVIRGOSNR\endcsname{\reviewed{\text{--}}}
\expandafter\def\csname GW250701_203440_MBTAVIRGOSNR\endcsname{\reviewed{\text{--}}}
\expandafter\def\csname GW250701_231746_MBTAVIRGOSNR\endcsname{\reviewed{\text{--}}}
\expandafter\def\csname GW250702_133200_MBTAVIRGOSNR\endcsname{\reviewed{\text{--}}}
\expandafter\def\csname GW250704_043048_MBTAVIRGOSNR\endcsname{\reviewed{\ensuremath{3.9}}}
\expandafter\def\csname GW250704_132820_MBTAVIRGOSNR\endcsname{\reviewed{\ensuremath{2.1}}}
\expandafter\def\csname GW250705_162956_MBTAVIRGOSNR\endcsname{\reviewed{\ensuremath{2.2}}}
\expandafter\def\csname GW250711_032725_MBTAVIRGOSNR\endcsname{\reviewed{\ensuremath{2.6}}}
\expandafter\def\csname GW250711_064646_MBTAVIRGOSNR\endcsname{\reviewed{\text{--}}}
\expandafter\def\csname GW250712_142532_MBTAVIRGOSNR\endcsname{\reviewed{\ensuremath{2.9}}}
\expandafter\def\csname GW250717_090104_MBTAVIRGOSNR\endcsname{\reviewed{\text{--}}}
\expandafter\def\csname GW250725_040944_MBTAVIRGOSNR\endcsname{\reviewed{\ensuremath{9.2}}}
\expandafter\def\csname GW250725_042050_MBTAVIRGOSNR\endcsname{\reviewed{\ensuremath{2.5}}}
\expandafter\def\csname GW250726_082815_MBTAVIRGOSNR\endcsname{\reviewed{\ensuremath{4.0}}}
\expandafter\def\csname GW250727_180329_MBTAVIRGOSNR\endcsname{\reviewed{\ensuremath{2.7}}}
\expandafter\def\csname GW250727_200148_MBTAVIRGOSNR\endcsname{\reviewed{\ensuremath{8.6}}}
\expandafter\def\csname GW250727_220426_MBTAVIRGOSNR\endcsname{\reviewed{\ensuremath{2.8}}}
\expandafter\def\csname GW250802_202512_MBTAVIRGOSNR\endcsname{\reviewed{\text{--}}}
\expandafter\def\csname GW250802_223937_MBTAVIRGOSNR\endcsname{\reviewed{\ensuremath{1.7}}}
\expandafter\def\csname GW250804_005531_MBTAVIRGOSNR\endcsname{\reviewed{\text{--}}}
\expandafter\def\csname GW250805_134908_MBTAVIRGOSNR\endcsname{\reviewed{\ensuremath{1.4}}}
\expandafter\def\csname GW250806_074831_MBTAVIRGOSNR\endcsname{\reviewed{\text{--}}}
\expandafter\def\csname GW250810_024336_MBTAVIRGOSNR\endcsname{\reviewed{\ensuremath{2.9}}}
\expandafter\def\csname GW250810_091103_MBTAVIRGOSNR\endcsname{\reviewed{\text{--}}}
\expandafter\def\csname GW250810_142357_MBTAVIRGOSNR\endcsname{\reviewed{\ensuremath{4.0}}}
\expandafter\def\csname GW250813_021200_MBTAVIRGOSNR\endcsname{\reviewed{\ensuremath{5.4}}}
\expandafter\def\csname GW250815_155141_MBTAVIRGOSNR\endcsname{\reviewed{\text{--}}}
\expandafter\def\csname GW250816_090243_MBTAVIRGOSNR\endcsname{\reviewed{\text{--}}}
\expandafter\def\csname GW250818_020858_MBTAVIRGOSNR\endcsname{\reviewed{\ensuremath{2.2}}}
\expandafter\def\csname GW250827_012757_MBTAVIRGOSNR\endcsname{\reviewed{\ensuremath{2.1}}}
\expandafter\def\csname GW250827_224940_MBTAVIRGOSNR\endcsname{\reviewed{\ensuremath{1.1}}}
\expandafter\def\csname GW250830_032709_MBTAVIRGOSNR\endcsname{\reviewed{\text{--}}}
\expandafter\def\csname GW250830_102418_MBTAVIRGOSNR\endcsname{\reviewed{\ensuremath{7.0}}}
\expandafter\def\csname GW250901_185941_MBTAVIRGOSNR\endcsname{\reviewed{\ensuremath{1.8}}}
\expandafter\def\csname GW250903_191818_MBTAVIRGOSNR\endcsname{\reviewed{\ensuremath{2.6}}}
\expandafter\def\csname GW250904_033307_MBTAVIRGOSNR\endcsname{\reviewed{\ensuremath{2.3}}}
\expandafter\def\csname GW250904_102208_MBTAVIRGOSNR\endcsname{\reviewed{\ensuremath{2.4}}}
\expandafter\def\csname GW250904_134952_MBTAVIRGOSNR\endcsname{\reviewed{\text{--}}}
\expandafter\def\csname GW250906_122359_MBTAVIRGOSNR\endcsname{\reviewed{\ensuremath{3.2}}}
\expandafter\def\csname GW250908_143428_MBTAVIRGOSNR\endcsname{\reviewed{\ensuremath{3.4}}}
\expandafter\def\csname GW250911_074639_MBTAVIRGOSNR\endcsname{\reviewed{\text{--}}}
\expandafter\def\csname GW250912_064008_MBTAVIRGOSNR\endcsname{\reviewed{\ensuremath{7.5}}}
\expandafter\def\csname GW250912_200417_MBTAVIRGOSNR\endcsname{\reviewed{\text{--}}}
\expandafter\def\csname GW250917_132154_MBTAVIRGOSNR\endcsname{\reviewed{\ensuremath{2.4}}}
\expandafter\def\csname GW250926_021111_MBTAVIRGOSNR\endcsname{\reviewed{\ensuremath{3.5}}}
\expandafter\def\csname GW250927_152448_MBTAVIRGOSNR\endcsname{\reviewed{\text{--}}}
\expandafter\def\csname GW250927_173041_MBTAVIRGOSNR\endcsname{\reviewed{\ensuremath{3.4}}}
\expandafter\def\csname GW250929_002732_MBTAVIRGOSNR\endcsname{\reviewed{\ensuremath{1.8}}}
\expandafter\def\csname GW250929_024108_MBTAVIRGOSNR\endcsname{\reviewed{\text{--}}}
\expandafter\def\csname GW251006_233717_MBTAVIRGOSNR\endcsname{\reviewed{\ensuremath{4.1}}}
\expandafter\def\csname GW251007_073016_MBTAVIRGOSNR\endcsname{\reviewed{\text{--}}}
\expandafter\def\csname GW251013_024414_MBTAVIRGOSNR\endcsname{\reviewed{\ensuremath{1.9}}}
\expandafter\def\csname GW251014_113323_MBTAVIRGOSNR\endcsname{\reviewed{\text{--}}}
\expandafter\def\csname GW251016_125505_MBTAVIRGOSNR\endcsname{\reviewed{\text{--}}}
\expandafter\def\csname GW251018_152547_MBTAVIRGOSNR\endcsname{\reviewed{\ensuremath{1.9}}}
\expandafter\def\csname GW251021_032215_MBTAVIRGOSNR\endcsname{\reviewed{\text{--}}}
\expandafter\def\csname GW251026_211605_MBTAVIRGOSNR\endcsname{\reviewed{\text{--}}}
\expandafter\def\csname GW251031_185915_MBTAVIRGOSNR\endcsname{\reviewed{\ensuremath{2.5}}}
\expandafter\def\csname GW251103_220526_MBTAVIRGOSNR\endcsname{\reviewed{\ensuremath{2.2}}}
\expandafter\def\csname GW251105_125919_MBTAVIRGOSNR\endcsname{\reviewed{\ensuremath{1.3}}}
\expandafter\def\csname GW251108_103243_MBTAVIRGOSNR\endcsname{\reviewed{\ensuremath{3.2}}}
\expandafter\def\csname GW251108_173726_MBTAVIRGOSNR\endcsname{\reviewed{\text{--}}}
\expandafter\def\csname GW251108_191328_MBTAVIRGOSNR\endcsname{\reviewed{\ensuremath{2.1}}}
\expandafter\def\csname GW251110_054357_MBTAVIRGOSNR\endcsname{\reviewed{\ensuremath{1.8}}}
\expandafter\def\csname GW251116_232221_MBTAVIRGOSNR\endcsname{\reviewed{\text{--}}}
\expandafter\def\csname GW251117_213833_MBTAVIRGOSNR\endcsname{\reviewed{\text{--}}}
\newcommand{\MBTAVIRGOSNR}[1]{\csname #1_MBTAVIRGOSNR\endcsname}

\expandafter\def\csname GW250129_035022_MBTAMEETSFARTHRESH\endcsname{\reviewed{}}
\expandafter\def\csname GW250129_170803_MBTAMEETSFARTHRESH\endcsname{\reviewed{}}
\expandafter\def\csname GW250131_031041_MBTAMEETSFARTHRESH\endcsname{\reviewed{}}
\expandafter\def\csname GW250202_184902_MBTAMEETSFARTHRESH\endcsname{\reviewed{\it }}
\expandafter\def\csname GW250204_052240_MBTAMEETSFARTHRESH\endcsname{\reviewed{\it }}
\expandafter\def\csname GW250204_055259_MBTAMEETSFARTHRESH\endcsname{\reviewed{}}
\expandafter\def\csname GW250205_103541_MBTAMEETSFARTHRESH\endcsname{\reviewed{}}
\expandafter\def\csname GW250205_215215_MBTAMEETSFARTHRESH\endcsname{\reviewed{\it }}
\expandafter\def\csname GW250206_212530_MBTAMEETSFARTHRESH\endcsname{\reviewed{\it }}
\expandafter\def\csname GW250207_115645_MBTAMEETSFARTHRESH\endcsname{\reviewed{}}
\expandafter\def\csname GW250207_160944_MBTAMEETSFARTHRESH\endcsname{\reviewed{\it }}
\expandafter\def\csname GW250208_035106_MBTAMEETSFARTHRESH\endcsname{\reviewed{\it }}
\expandafter\def\csname GW250208_112702_MBTAMEETSFARTHRESH\endcsname{\reviewed{\it }}
\expandafter\def\csname GW250209_211438_MBTAMEETSFARTHRESH\endcsname{\reviewed{\it }}
\expandafter\def\csname GW250210_123213_MBTAMEETSFARTHRESH\endcsname{\reviewed{}}
\expandafter\def\csname GW250211_022546_MBTAMEETSFARTHRESH\endcsname{\reviewed{}}
\expandafter\def\csname GW250211_043543_MBTAMEETSFARTHRESH\endcsname{\reviewed{\it }}
\expandafter\def\csname GW250213_151127_MBTAMEETSFARTHRESH\endcsname{\reviewed{}}
\expandafter\def\csname GW250226_224838_MBTAMEETSFARTHRESH\endcsname{\reviewed{}}
\expandafter\def\csname GW250227_001245_MBTAMEETSFARTHRESH\endcsname{\reviewed{}}
\expandafter\def\csname GW250228_013839_MBTAMEETSFARTHRESH\endcsname{\reviewed{}}
\expandafter\def\csname GW250304_014131_MBTAMEETSFARTHRESH\endcsname{\reviewed{}}
\expandafter\def\csname GW250304_062245_MBTAMEETSFARTHRESH\endcsname{\reviewed{}}
\expandafter\def\csname GW250313_022623_MBTAMEETSFARTHRESH\endcsname{\reviewed{}}
\expandafter\def\csname GW250315_015805_MBTAMEETSFARTHRESH\endcsname{\reviewed{}}
\expandafter\def\csname GW250319_062536_MBTAMEETSFARTHRESH\endcsname{\reviewed{\it }}
\expandafter\def\csname GW250319_125814_MBTAMEETSFARTHRESH\endcsname{\reviewed{\it }}
\expandafter\def\csname GW250321_024326_MBTAMEETSFARTHRESH\endcsname{\reviewed{\it }}
\expandafter\def\csname GW250326_015406_MBTAMEETSFARTHRESH\endcsname{\reviewed{}}
\expandafter\def\csname GW250327_015331_MBTAMEETSFARTHRESH\endcsname{\reviewed{}}
\expandafter\def\csname GW250328_054027_MBTAMEETSFARTHRESH\endcsname{\reviewed{}}
\expandafter\def\csname GW250331_013448_MBTAMEETSFARTHRESH\endcsname{\reviewed{}}
\expandafter\def\csname GW250619_203353_MBTAMEETSFARTHRESH\endcsname{\reviewed{}}
\expandafter\def\csname GW250628_182319_MBTAMEETSFARTHRESH\endcsname{\reviewed{}}
\expandafter\def\csname GW250629_055036_MBTAMEETSFARTHRESH\endcsname{\reviewed{}}
\expandafter\def\csname GW250629_121304_MBTAMEETSFARTHRESH\endcsname{\reviewed{}}
\expandafter\def\csname GW250701_203440_MBTAMEETSFARTHRESH\endcsname{\reviewed{}}
\expandafter\def\csname GW250701_231746_MBTAMEETSFARTHRESH\endcsname{\reviewed{}}
\expandafter\def\csname GW250702_133200_MBTAMEETSFARTHRESH\endcsname{\reviewed{\it }}
\expandafter\def\csname GW250704_043048_MBTAMEETSFARTHRESH\endcsname{\reviewed{}}
\expandafter\def\csname GW250704_132820_MBTAMEETSFARTHRESH\endcsname{\reviewed{\it }}
\expandafter\def\csname GW250705_162956_MBTAMEETSFARTHRESH\endcsname{\reviewed{}}
\expandafter\def\csname GW250711_032725_MBTAMEETSFARTHRESH\endcsname{\reviewed{}}
\expandafter\def\csname GW250711_064646_MBTAMEETSFARTHRESH\endcsname{\reviewed{}}
\expandafter\def\csname GW250712_142532_MBTAMEETSFARTHRESH\endcsname{\reviewed{}}
\expandafter\def\csname GW250717_090104_MBTAMEETSFARTHRESH\endcsname{\reviewed{\it }}
\expandafter\def\csname GW250725_040944_MBTAMEETSFARTHRESH\endcsname{\reviewed{}}
\expandafter\def\csname GW250725_042050_MBTAMEETSFARTHRESH\endcsname{\reviewed{}}
\expandafter\def\csname GW250726_082815_MBTAMEETSFARTHRESH\endcsname{\reviewed{}}
\expandafter\def\csname GW250727_180329_MBTAMEETSFARTHRESH\endcsname{\reviewed{}}
\expandafter\def\csname GW250727_200148_MBTAMEETSFARTHRESH\endcsname{\reviewed{}}
\expandafter\def\csname GW250727_220426_MBTAMEETSFARTHRESH\endcsname{\reviewed{\it }}
\expandafter\def\csname GW250802_202512_MBTAMEETSFARTHRESH\endcsname{\reviewed{\it }}
\expandafter\def\csname GW250802_223937_MBTAMEETSFARTHRESH\endcsname{\reviewed{\it }}
\expandafter\def\csname GW250804_005531_MBTAMEETSFARTHRESH\endcsname{\reviewed{}}
\expandafter\def\csname GW250805_134908_MBTAMEETSFARTHRESH\endcsname{\reviewed{\it }}
\expandafter\def\csname GW250806_074831_MBTAMEETSFARTHRESH\endcsname{\reviewed{}}
\expandafter\def\csname GW250810_024336_MBTAMEETSFARTHRESH\endcsname{\reviewed{\it }}
\expandafter\def\csname GW250810_091103_MBTAMEETSFARTHRESH\endcsname{\reviewed{}}
\expandafter\def\csname GW250810_142357_MBTAMEETSFARTHRESH\endcsname{\reviewed{}}
\expandafter\def\csname GW250813_021200_MBTAMEETSFARTHRESH\endcsname{\reviewed{}}
\expandafter\def\csname GW250815_155141_MBTAMEETSFARTHRESH\endcsname{\reviewed{}}
\expandafter\def\csname GW250816_090243_MBTAMEETSFARTHRESH\endcsname{\reviewed{}}
\expandafter\def\csname GW250818_020858_MBTAMEETSFARTHRESH\endcsname{\reviewed{}}
\expandafter\def\csname GW250827_012757_MBTAMEETSFARTHRESH\endcsname{\reviewed{}}
\expandafter\def\csname GW250827_224940_MBTAMEETSFARTHRESH\endcsname{\reviewed{}}
\expandafter\def\csname GW250830_032709_MBTAMEETSFARTHRESH\endcsname{\reviewed{\it }}
\expandafter\def\csname GW250830_102418_MBTAMEETSFARTHRESH\endcsname{\reviewed{}}
\expandafter\def\csname GW250901_185941_MBTAMEETSFARTHRESH\endcsname{\reviewed{\it }}
\expandafter\def\csname GW250903_191818_MBTAMEETSFARTHRESH\endcsname{\reviewed{\it }}
\expandafter\def\csname GW250904_033307_MBTAMEETSFARTHRESH\endcsname{\reviewed{}}
\expandafter\def\csname GW250904_102208_MBTAMEETSFARTHRESH\endcsname{\reviewed{}}
\expandafter\def\csname GW250904_134952_MBTAMEETSFARTHRESH\endcsname{\reviewed{}}
\expandafter\def\csname GW250906_122359_MBTAMEETSFARTHRESH\endcsname{\reviewed{}}
\expandafter\def\csname GW250908_143428_MBTAMEETSFARTHRESH\endcsname{\reviewed{\it }}
\expandafter\def\csname GW250911_074639_MBTAMEETSFARTHRESH\endcsname{\reviewed{}}
\expandafter\def\csname GW250912_064008_MBTAMEETSFARTHRESH\endcsname{\reviewed{\it }}
\expandafter\def\csname GW250912_200417_MBTAMEETSFARTHRESH\endcsname{\reviewed{}}
\expandafter\def\csname GW250917_132154_MBTAMEETSFARTHRESH\endcsname{\reviewed{}}
\expandafter\def\csname GW250926_021111_MBTAMEETSFARTHRESH\endcsname{\reviewed{\it }}
\expandafter\def\csname GW250927_152448_MBTAMEETSFARTHRESH\endcsname{\reviewed{}}
\expandafter\def\csname GW250927_173041_MBTAMEETSFARTHRESH\endcsname{\reviewed{\it }}
\expandafter\def\csname GW250929_002732_MBTAMEETSFARTHRESH\endcsname{\reviewed{\it }}
\expandafter\def\csname GW250929_024108_MBTAMEETSFARTHRESH\endcsname{\reviewed{\it }}
\expandafter\def\csname GW251006_233717_MBTAMEETSFARTHRESH\endcsname{\reviewed{}}
\expandafter\def\csname GW251007_073016_MBTAMEETSFARTHRESH\endcsname{\reviewed{\it }}
\expandafter\def\csname GW251013_024414_MBTAMEETSFARTHRESH\endcsname{\reviewed{}}
\expandafter\def\csname GW251014_113323_MBTAMEETSFARTHRESH\endcsname{\reviewed{}}
\expandafter\def\csname GW251016_125505_MBTAMEETSFARTHRESH\endcsname{\reviewed{}}
\expandafter\def\csname GW251018_152547_MBTAMEETSFARTHRESH\endcsname{\reviewed{}}
\expandafter\def\csname GW251021_032215_MBTAMEETSFARTHRESH\endcsname{\reviewed{}}
\expandafter\def\csname GW251026_211605_MBTAMEETSFARTHRESH\endcsname{\reviewed{}}
\expandafter\def\csname GW251031_185915_MBTAMEETSFARTHRESH\endcsname{\reviewed{}}
\expandafter\def\csname GW251103_220526_MBTAMEETSFARTHRESH\endcsname{\reviewed{}}
\expandafter\def\csname GW251105_125919_MBTAMEETSFARTHRESH\endcsname{\reviewed{}}
\expandafter\def\csname GW251108_103243_MBTAMEETSFARTHRESH\endcsname{\reviewed{}}
\expandafter\def\csname GW251108_173726_MBTAMEETSFARTHRESH\endcsname{\reviewed{}}
\expandafter\def\csname GW251108_191328_MBTAMEETSFARTHRESH\endcsname{\reviewed{}}
\expandafter\def\csname GW251110_054357_MBTAMEETSFARTHRESH\endcsname{\reviewed{\it }}
\expandafter\def\csname GW251116_232221_MBTAMEETSFARTHRESH\endcsname{\reviewed{}}
\expandafter\def\csname GW251117_213833_MBTAMEETSFARTHRESH\endcsname{\reviewed{}}
\newcommand{\MBTAMEETSFARTHRESH}[1]{\csname #1_MBTAMEETSFARTHRESH\endcsname}

\expandafter\def\csname GW250129_035022_PYCBCFAR\endcsname{\reviewed{\text{--}}}
\expandafter\def\csname GW250129_170803_PYCBCFAR\endcsname{\reviewed{\text{--}}}
\expandafter\def\csname GW250131_031041_PYCBCFAR\endcsname{\reviewed{\ensuremath{8.7}}}
\expandafter\def\csname GW250202_184902_PYCBCFAR\endcsname{\reviewed{\ensuremath{0.83}}}
\expandafter\def\csname GW250204_052240_PYCBCFAR\endcsname{\reviewed{\ensuremath{10}}}
\expandafter\def\csname GW250204_055259_PYCBCFAR\endcsname{\reviewed{\ensuremath{3.2 \times 10^{-5}}}}
\expandafter\def\csname GW250205_103541_PYCBCFAR\endcsname{\reviewed{\ensuremath{3.2 \times 10^{-5}}}}
\expandafter\def\csname GW250205_215215_PYCBCFAR\endcsname{\reviewed{\ensuremath{0.0083}}}
\expandafter\def\csname GW250206_212530_PYCBCFAR\endcsname{\reviewed{\text{--}}}
\expandafter\def\csname GW250207_115645_PYCBCFAR\endcsname{\reviewed{\ensuremath{< \ensuremath{1.0 \times 10^{-5}}}}}
\expandafter\def\csname GW250207_160944_PYCBCFAR\endcsname{\reviewed{\ensuremath{130}}}
\expandafter\def\csname GW250208_035106_PYCBCFAR\endcsname{\reviewed{\text{--}}}
\expandafter\def\csname GW250208_112702_PYCBCFAR\endcsname{\reviewed{\text{--}}}
\expandafter\def\csname GW250209_211438_PYCBCFAR\endcsname{\reviewed{\ensuremath{8.4}}}
\expandafter\def\csname GW250210_123213_PYCBCFAR\endcsname{\reviewed{\text{--}}}
\expandafter\def\csname GW250211_022546_PYCBCFAR\endcsname{\reviewed{\ensuremath{1.2 \times 10^{-4}}}}
\expandafter\def\csname GW250211_043543_PYCBCFAR\endcsname{\reviewed{\ensuremath{0.041}}}
\expandafter\def\csname GW250213_151127_PYCBCFAR\endcsname{\reviewed{\ensuremath{1.5 \times 10^{-4}}}}
\expandafter\def\csname GW250226_224838_PYCBCFAR\endcsname{\reviewed{\ensuremath{0.16}}}
\expandafter\def\csname GW250227_001245_PYCBCFAR\endcsname{\reviewed{\ensuremath{0.88}}}
\expandafter\def\csname GW250228_013839_PYCBCFAR\endcsname{\reviewed{\ensuremath{110}}}
\expandafter\def\csname GW250304_014131_PYCBCFAR\endcsname{\reviewed{\ensuremath{1.3}}}
\expandafter\def\csname GW250304_062245_PYCBCFAR\endcsname{\reviewed{\ensuremath{1.5}}}
\expandafter\def\csname GW250313_022623_PYCBCFAR\endcsname{\reviewed{\ensuremath{140}}}
\expandafter\def\csname GW250315_015805_PYCBCFAR\endcsname{\reviewed{\text{--}}}
\expandafter\def\csname GW250319_062536_PYCBCFAR\endcsname{\reviewed{\text{--}}}
\expandafter\def\csname GW250319_125814_PYCBCFAR\endcsname{\reviewed{\ensuremath{9.2}}}
\expandafter\def\csname GW250321_024326_PYCBCFAR\endcsname{\reviewed{\text{--}}}
\expandafter\def\csname GW250326_015406_PYCBCFAR\endcsname{\reviewed{\ensuremath{2.9 \times 10^{-4}}}}
\expandafter\def\csname GW250327_015331_PYCBCFAR\endcsname{\reviewed{\ensuremath{11}}}
\expandafter\def\csname GW250328_054027_PYCBCFAR\endcsname{\reviewed{\ensuremath{3.5 \times 10^{-5}}}}
\expandafter\def\csname GW250331_013448_PYCBCFAR\endcsname{\reviewed{\ensuremath{3.5 \times 10^{-5}}}}
\expandafter\def\csname GW250619_203353_PYCBCFAR\endcsname{\reviewed{\text{--}}}
\expandafter\def\csname GW250628_182319_PYCBCFAR\endcsname{\reviewed{\ensuremath{6.9 \times 10^{-5}}}}
\expandafter\def\csname GW250629_055036_PYCBCFAR\endcsname{\reviewed{\ensuremath{1.7}}}
\expandafter\def\csname GW250629_121304_PYCBCFAR\endcsname{\reviewed{\ensuremath{0.058}}}
\expandafter\def\csname GW250701_203440_PYCBCFAR\endcsname{\reviewed{\ensuremath{0.0010}}}
\expandafter\def\csname GW250701_231746_PYCBCFAR\endcsname{\reviewed{\ensuremath{0.0010}}}
\expandafter\def\csname GW250702_133200_PYCBCFAR\endcsname{\reviewed{\ensuremath{3.3}}}
\expandafter\def\csname GW250704_043048_PYCBCFAR\endcsname{\reviewed{\ensuremath{6.9 \times 10^{-5}}}}
\expandafter\def\csname GW250704_132820_PYCBCFAR\endcsname{\reviewed{\ensuremath{150}}}
\expandafter\def\csname GW250705_162956_PYCBCFAR\endcsname{\reviewed{\ensuremath{0.0013}}}
\expandafter\def\csname GW250711_032725_PYCBCFAR\endcsname{\reviewed{\ensuremath{0.98}}}
\expandafter\def\csname GW250711_064646_PYCBCFAR\endcsname{\reviewed{\text{--}}}
\expandafter\def\csname GW250712_142532_PYCBCFAR\endcsname{\reviewed{\ensuremath{0.0053}}}
\expandafter\def\csname GW250717_090104_PYCBCFAR\endcsname{\reviewed{\ensuremath{0.44}}}
\expandafter\def\csname GW250725_040944_PYCBCFAR\endcsname{\reviewed{\ensuremath{0.17}}}
\expandafter\def\csname GW250725_042050_PYCBCFAR\endcsname{\reviewed{\ensuremath{0.0063}}}
\expandafter\def\csname GW250726_082815_PYCBCFAR\endcsname{\reviewed{\ensuremath{0.023}}}
\expandafter\def\csname GW250727_180329_PYCBCFAR\endcsname{\reviewed{\ensuremath{6.1 \times 10^{-5}}}}
\expandafter\def\csname GW250727_200148_PYCBCFAR\endcsname{\reviewed{\ensuremath{7.1 \times 10^{-5}}}}
\expandafter\def\csname GW250727_220426_PYCBCFAR\endcsname{\reviewed{\ensuremath{190}}}
\expandafter\def\csname GW250802_202512_PYCBCFAR\endcsname{\reviewed{\ensuremath{3.8}}}
\expandafter\def\csname GW250802_223937_PYCBCFAR\endcsname{\reviewed{\ensuremath{83}}}
\expandafter\def\csname GW250804_005531_PYCBCFAR\endcsname{\reviewed{\ensuremath{11}}}
\expandafter\def\csname GW250805_134908_PYCBCFAR\endcsname{\reviewed{\text{--}}}
\expandafter\def\csname GW250806_074831_PYCBCFAR\endcsname{\reviewed{\ensuremath{3.7}}}
\expandafter\def\csname GW250810_024336_PYCBCFAR\endcsname{\reviewed{\ensuremath{160}}}
\expandafter\def\csname GW250810_091103_PYCBCFAR\endcsname{\reviewed{\ensuremath{2.5}}}
\expandafter\def\csname GW250810_142357_PYCBCFAR\endcsname{\reviewed{\ensuremath{0.059}}}
\expandafter\def\csname GW250813_021200_PYCBCFAR\endcsname{\reviewed{\ensuremath{2.2 \times 10^{-5}}}}
\expandafter\def\csname GW250815_155141_PYCBCFAR\endcsname{\reviewed{\text{--}}}
\expandafter\def\csname GW250816_090243_PYCBCFAR\endcsname{\reviewed{\ensuremath{5.2}}}
\expandafter\def\csname GW250818_020858_PYCBCFAR\endcsname{\reviewed{\ensuremath{0.021}}}
\expandafter\def\csname GW250827_012757_PYCBCFAR\endcsname{\reviewed{\ensuremath{3.8 \times 10^{-5}}}}
\expandafter\def\csname GW250827_224940_PYCBCFAR\endcsname{\reviewed{\ensuremath{3.8 \times 10^{-5}}}}
\expandafter\def\csname GW250830_032709_PYCBCFAR\endcsname{\reviewed{\ensuremath{< \ensuremath{1.0 \times 10^{-5}}}}}
\expandafter\def\csname GW250830_102418_PYCBCFAR\endcsname{\reviewed{\ensuremath{3.8 \times 10^{-5}}}}
\expandafter\def\csname GW250901_185941_PYCBCFAR\endcsname{\reviewed{\ensuremath{5.9 \times 10^{-4}}}}
\expandafter\def\csname GW250903_191818_PYCBCFAR\endcsname{\reviewed{\ensuremath{2.5}}}
\expandafter\def\csname GW250904_033307_PYCBCFAR\endcsname{\reviewed{\ensuremath{5.7 \times 10^{-5}}}}
\expandafter\def\csname GW250904_102208_PYCBCFAR\endcsname{\reviewed{\ensuremath{5.6 \times 10^{-5}}}}
\expandafter\def\csname GW250904_134952_PYCBCFAR\endcsname{\reviewed{\ensuremath{1.5 \times 10^{-5}}}}
\expandafter\def\csname GW250906_122359_PYCBCFAR\endcsname{\reviewed{\ensuremath{5.6 \times 10^{-5}}}}
\expandafter\def\csname GW250908_143428_PYCBCFAR\endcsname{\reviewed{\ensuremath{17}}}
\expandafter\def\csname GW250911_074639_PYCBCFAR\endcsname{\reviewed{\ensuremath{1.4 \times 10^{-5}}}}
\expandafter\def\csname GW250912_064008_PYCBCFAR\endcsname{\reviewed{\ensuremath{< \ensuremath{1.0 \times 10^{-5}}}}}
\expandafter\def\csname GW250912_200417_PYCBCFAR\endcsname{\reviewed{\ensuremath{180}}}
\expandafter\def\csname GW250917_132154_PYCBCFAR\endcsname{\reviewed{\ensuremath{0.20}}}
\expandafter\def\csname GW250926_021111_PYCBCFAR\endcsname{\reviewed{\ensuremath{31}}}
\expandafter\def\csname GW250927_152448_PYCBCFAR\endcsname{\reviewed{\ensuremath{0.22}}}
\expandafter\def\csname GW250927_173041_PYCBCFAR\endcsname{\reviewed{\ensuremath{0.48}}}
\expandafter\def\csname GW250929_002732_PYCBCFAR\endcsname{\reviewed{\ensuremath{6.5}}}
\expandafter\def\csname GW250929_024108_PYCBCFAR\endcsname{\reviewed{\ensuremath{31}}}
\expandafter\def\csname GW251006_233717_PYCBCFAR\endcsname{\reviewed{\ensuremath{3.2 \times 10^{-5}}}}
\expandafter\def\csname GW251007_073016_PYCBCFAR\endcsname{\reviewed{\text{--}}}
\expandafter\def\csname GW251013_024414_PYCBCFAR\endcsname{\reviewed{\ensuremath{0.0011}}}
\expandafter\def\csname GW251014_113323_PYCBCFAR\endcsname{\reviewed{\ensuremath{< \ensuremath{1.0 \times 10^{-5}}}}}
\expandafter\def\csname GW251016_125505_PYCBCFAR\endcsname{\reviewed{\text{--}}}
\expandafter\def\csname GW251018_152547_PYCBCFAR\endcsname{\reviewed{\ensuremath{1.2 \times 10^{-4}}}}
\expandafter\def\csname GW251021_032215_PYCBCFAR\endcsname{\reviewed{\ensuremath{0.62}}}
\expandafter\def\csname GW251026_211605_PYCBCFAR\endcsname{\reviewed{\ensuremath{1.1 \times 10^{-5}}}}
\expandafter\def\csname GW251031_185915_PYCBCFAR\endcsname{\reviewed{\ensuremath{0.0023}}}
\expandafter\def\csname GW251103_220526_PYCBCFAR\endcsname{\reviewed{\ensuremath{5.2 \times 10^{-4}}}}
\expandafter\def\csname GW251105_125919_PYCBCFAR\endcsname{\reviewed{\ensuremath{4.9 \times 10^{-5}}}}
\expandafter\def\csname GW251108_103243_PYCBCFAR\endcsname{\reviewed{\ensuremath{3.9 \times 10^{-5}}}}
\expandafter\def\csname GW251108_173726_PYCBCFAR\endcsname{\reviewed{\text{--}}}
\expandafter\def\csname GW251108_191328_PYCBCFAR\endcsname{\reviewed{\ensuremath{0.0020}}}
\expandafter\def\csname GW251110_054357_PYCBCFAR\endcsname{\reviewed{\ensuremath{3.5}}}
\expandafter\def\csname GW251116_232221_PYCBCFAR\endcsname{\reviewed{\ensuremath{< \ensuremath{1.0 \times 10^{-5}}}}}
\expandafter\def\csname GW251117_213833_PYCBCFAR\endcsname{\reviewed{\ensuremath{< \ensuremath{1.0 \times 10^{-5}}}}}
\newcommand{\PYCBCFAR}[1]{\csname #1_PYCBCFAR\endcsname}

\expandafter\def\csname GW250129_035022_PYCBCIFAR\endcsname{\reviewed{\text{--}}}
\expandafter\def\csname GW250129_170803_PYCBCIFAR\endcsname{\reviewed{\text{--}}}
\expandafter\def\csname GW250131_031041_PYCBCIFAR\endcsname{\reviewed{\ensuremath{0.11}}}
\expandafter\def\csname GW250202_184902_PYCBCIFAR\endcsname{\reviewed{\ensuremath{1.2}}}
\expandafter\def\csname GW250204_052240_PYCBCIFAR\endcsname{\reviewed{\ensuremath{0.097}}}
\expandafter\def\csname GW250204_055259_PYCBCIFAR\endcsname{\reviewed{\ensuremath{3.1 \times 10^{4}}}}
\expandafter\def\csname GW250205_103541_PYCBCIFAR\endcsname{\reviewed{\ensuremath{3.1 \times 10^{4}}}}
\expandafter\def\csname GW250205_215215_PYCBCIFAR\endcsname{\reviewed{\ensuremath{120}}}
\expandafter\def\csname GW250206_212530_PYCBCIFAR\endcsname{\reviewed{\text{--}}}
\expandafter\def\csname GW250207_115645_PYCBCIFAR\endcsname{\reviewed{\ensuremath{1.0 \times 10^{5}}}}
\expandafter\def\csname GW250207_160944_PYCBCIFAR\endcsname{\reviewed{\ensuremath{0.0079}}}
\expandafter\def\csname GW250208_035106_PYCBCIFAR\endcsname{\reviewed{\text{--}}}
\expandafter\def\csname GW250208_112702_PYCBCIFAR\endcsname{\reviewed{\text{--}}}
\expandafter\def\csname GW250209_211438_PYCBCIFAR\endcsname{\reviewed{\ensuremath{0.12}}}
\expandafter\def\csname GW250210_123213_PYCBCIFAR\endcsname{\reviewed{\text{--}}}
\expandafter\def\csname GW250211_022546_PYCBCIFAR\endcsname{\reviewed{\ensuremath{8.7 \times 10^{3}}}}
\expandafter\def\csname GW250211_043543_PYCBCIFAR\endcsname{\reviewed{\ensuremath{24}}}
\expandafter\def\csname GW250213_151127_PYCBCIFAR\endcsname{\reviewed{\ensuremath{6.5 \times 10^{3}}}}
\expandafter\def\csname GW250226_224838_PYCBCIFAR\endcsname{\reviewed{\ensuremath{6.3}}}
\expandafter\def\csname GW250227_001245_PYCBCIFAR\endcsname{\reviewed{\ensuremath{1.1}}}
\expandafter\def\csname GW250228_013839_PYCBCIFAR\endcsname{\reviewed{\ensuremath{0.0087}}}
\expandafter\def\csname GW250304_014131_PYCBCIFAR\endcsname{\reviewed{\ensuremath{0.76}}}
\expandafter\def\csname GW250304_062245_PYCBCIFAR\endcsname{\reviewed{\ensuremath{0.67}}}
\expandafter\def\csname GW250313_022623_PYCBCIFAR\endcsname{\reviewed{\ensuremath{0.0071}}}
\expandafter\def\csname GW250315_015805_PYCBCIFAR\endcsname{\reviewed{\text{--}}}
\expandafter\def\csname GW250319_062536_PYCBCIFAR\endcsname{\reviewed{\text{--}}}
\expandafter\def\csname GW250319_125814_PYCBCIFAR\endcsname{\reviewed{\ensuremath{0.11}}}
\expandafter\def\csname GW250321_024326_PYCBCIFAR\endcsname{\reviewed{\text{--}}}
\expandafter\def\csname GW250326_015406_PYCBCIFAR\endcsname{\reviewed{\ensuremath{3.4 \times 10^{3}}}}
\expandafter\def\csname GW250327_015331_PYCBCIFAR\endcsname{\reviewed{\ensuremath{0.094}}}
\expandafter\def\csname GW250328_054027_PYCBCIFAR\endcsname{\reviewed{\ensuremath{2.8 \times 10^{4}}}}
\expandafter\def\csname GW250331_013448_PYCBCIFAR\endcsname{\reviewed{\ensuremath{2.8 \times 10^{4}}}}
\expandafter\def\csname GW250619_203353_PYCBCIFAR\endcsname{\reviewed{\text{--}}}
\expandafter\def\csname GW250628_182319_PYCBCIFAR\endcsname{\reviewed{\ensuremath{1.5 \times 10^{4}}}}
\expandafter\def\csname GW250629_055036_PYCBCIFAR\endcsname{\reviewed{\ensuremath{0.59}}}
\expandafter\def\csname GW250629_121304_PYCBCIFAR\endcsname{\reviewed{\ensuremath{17}}}
\expandafter\def\csname GW250701_203440_PYCBCIFAR\endcsname{\reviewed{\ensuremath{1000}}}
\expandafter\def\csname GW250701_231746_PYCBCIFAR\endcsname{\reviewed{\ensuremath{1000}}}
\expandafter\def\csname GW250702_133200_PYCBCIFAR\endcsname{\reviewed{\ensuremath{0.31}}}
\expandafter\def\csname GW250704_043048_PYCBCIFAR\endcsname{\reviewed{\ensuremath{1.5 \times 10^{4}}}}
\expandafter\def\csname GW250704_132820_PYCBCIFAR\endcsname{\reviewed{\ensuremath{0.0067}}}
\expandafter\def\csname GW250705_162956_PYCBCIFAR\endcsname{\reviewed{\ensuremath{750}}}
\expandafter\def\csname GW250711_032725_PYCBCIFAR\endcsname{\reviewed{\ensuremath{1.0}}}
\expandafter\def\csname GW250711_064646_PYCBCIFAR\endcsname{\reviewed{\text{--}}}
\expandafter\def\csname GW250712_142532_PYCBCIFAR\endcsname{\reviewed{\ensuremath{190}}}
\expandafter\def\csname GW250717_090104_PYCBCIFAR\endcsname{\reviewed{\ensuremath{2.3}}}
\expandafter\def\csname GW250725_040944_PYCBCIFAR\endcsname{\reviewed{\ensuremath{5.9}}}
\expandafter\def\csname GW250725_042050_PYCBCIFAR\endcsname{\reviewed{\ensuremath{160}}}
\expandafter\def\csname GW250726_082815_PYCBCIFAR\endcsname{\reviewed{\ensuremath{43}}}
\expandafter\def\csname GW250727_180329_PYCBCIFAR\endcsname{\reviewed{\ensuremath{1.6 \times 10^{4}}}}
\expandafter\def\csname GW250727_200148_PYCBCIFAR\endcsname{\reviewed{\ensuremath{1.4 \times 10^{4}}}}
\expandafter\def\csname GW250727_220426_PYCBCIFAR\endcsname{\reviewed{\ensuremath{0.0052}}}
\expandafter\def\csname GW250802_202512_PYCBCIFAR\endcsname{\reviewed{\ensuremath{0.26}}}
\expandafter\def\csname GW250802_223937_PYCBCIFAR\endcsname{\reviewed{\ensuremath{0.012}}}
\expandafter\def\csname GW250804_005531_PYCBCIFAR\endcsname{\reviewed{\ensuremath{0.087}}}
\expandafter\def\csname GW250805_134908_PYCBCIFAR\endcsname{\reviewed{\text{--}}}
\expandafter\def\csname GW250806_074831_PYCBCIFAR\endcsname{\reviewed{\ensuremath{0.27}}}
\expandafter\def\csname GW250810_024336_PYCBCIFAR\endcsname{\reviewed{\ensuremath{0.0062}}}
\expandafter\def\csname GW250810_091103_PYCBCIFAR\endcsname{\reviewed{\ensuremath{0.41}}}
\expandafter\def\csname GW250810_142357_PYCBCIFAR\endcsname{\reviewed{\ensuremath{17}}}
\expandafter\def\csname GW250813_021200_PYCBCIFAR\endcsname{\reviewed{\ensuremath{4.5 \times 10^{4}}}}
\expandafter\def\csname GW250815_155141_PYCBCIFAR\endcsname{\reviewed{\text{--}}}
\expandafter\def\csname GW250816_090243_PYCBCIFAR\endcsname{\reviewed{\ensuremath{0.19}}}
\expandafter\def\csname GW250818_020858_PYCBCIFAR\endcsname{\reviewed{\ensuremath{48}}}
\expandafter\def\csname GW250827_012757_PYCBCIFAR\endcsname{\reviewed{\ensuremath{2.6 \times 10^{4}}}}
\expandafter\def\csname GW250827_224940_PYCBCIFAR\endcsname{\reviewed{\ensuremath{2.6 \times 10^{4}}}}
\expandafter\def\csname GW250830_032709_PYCBCIFAR\endcsname{\reviewed{\ensuremath{1.0 \times 10^{5}}}}
\expandafter\def\csname GW250830_102418_PYCBCIFAR\endcsname{\reviewed{\ensuremath{2.6 \times 10^{4}}}}
\expandafter\def\csname GW250901_185941_PYCBCIFAR\endcsname{\reviewed{\ensuremath{1.7 \times 10^{3}}}}
\expandafter\def\csname GW250903_191818_PYCBCIFAR\endcsname{\reviewed{\ensuremath{0.41}}}
\expandafter\def\csname GW250904_033307_PYCBCIFAR\endcsname{\reviewed{\ensuremath{1.8 \times 10^{4}}}}
\expandafter\def\csname GW250904_102208_PYCBCIFAR\endcsname{\reviewed{\ensuremath{1.8 \times 10^{4}}}}
\expandafter\def\csname GW250904_134952_PYCBCIFAR\endcsname{\reviewed{\ensuremath{6.9 \times 10^{4}}}}
\expandafter\def\csname GW250906_122359_PYCBCIFAR\endcsname{\reviewed{\ensuremath{1.8 \times 10^{4}}}}
\expandafter\def\csname GW250908_143428_PYCBCIFAR\endcsname{\reviewed{\ensuremath{0.060}}}
\expandafter\def\csname GW250911_074639_PYCBCIFAR\endcsname{\reviewed{\ensuremath{6.9 \times 10^{4}}}}
\expandafter\def\csname GW250912_064008_PYCBCIFAR\endcsname{\reviewed{\ensuremath{1.0 \times 10^{5}}}}
\expandafter\def\csname GW250912_200417_PYCBCIFAR\endcsname{\reviewed{\ensuremath{0.0054}}}
\expandafter\def\csname GW250917_132154_PYCBCIFAR\endcsname{\reviewed{\ensuremath{4.9}}}
\expandafter\def\csname GW250926_021111_PYCBCIFAR\endcsname{\reviewed{\ensuremath{0.032}}}
\expandafter\def\csname GW250927_152448_PYCBCIFAR\endcsname{\reviewed{\ensuremath{4.5}}}
\expandafter\def\csname GW250927_173041_PYCBCIFAR\endcsname{\reviewed{\ensuremath{2.1}}}
\expandafter\def\csname GW250929_002732_PYCBCIFAR\endcsname{\reviewed{\ensuremath{0.15}}}
\expandafter\def\csname GW250929_024108_PYCBCIFAR\endcsname{\reviewed{\ensuremath{0.032}}}
\expandafter\def\csname GW251006_233717_PYCBCIFAR\endcsname{\reviewed{\ensuremath{3.1 \times 10^{4}}}}
\expandafter\def\csname GW251007_073016_PYCBCIFAR\endcsname{\reviewed{\text{--}}}
\expandafter\def\csname GW251013_024414_PYCBCIFAR\endcsname{\reviewed{\ensuremath{930}}}
\expandafter\def\csname GW251014_113323_PYCBCIFAR\endcsname{\reviewed{\ensuremath{1.0 \times 10^{5}}}}
\expandafter\def\csname GW251016_125505_PYCBCIFAR\endcsname{\reviewed{\text{--}}}
\expandafter\def\csname GW251018_152547_PYCBCIFAR\endcsname{\reviewed{\ensuremath{8.3 \times 10^{3}}}}
\expandafter\def\csname GW251021_032215_PYCBCIFAR\endcsname{\reviewed{\ensuremath{1.6}}}
\expandafter\def\csname GW251026_211605_PYCBCIFAR\endcsname{\reviewed{\ensuremath{9.4 \times 10^{4}}}}
\expandafter\def\csname GW251031_185915_PYCBCIFAR\endcsname{\reviewed{\ensuremath{440}}}
\expandafter\def\csname GW251103_220526_PYCBCIFAR\endcsname{\reviewed{\ensuremath{1.9 \times 10^{3}}}}
\expandafter\def\csname GW251105_125919_PYCBCIFAR\endcsname{\reviewed{\ensuremath{2.0 \times 10^{4}}}}
\expandafter\def\csname GW251108_103243_PYCBCIFAR\endcsname{\reviewed{\ensuremath{2.5 \times 10^{4}}}}
\expandafter\def\csname GW251108_173726_PYCBCIFAR\endcsname{\reviewed{\text{--}}}
\expandafter\def\csname GW251108_191328_PYCBCIFAR\endcsname{\reviewed{\ensuremath{500}}}
\expandafter\def\csname GW251110_054357_PYCBCIFAR\endcsname{\reviewed{\ensuremath{0.29}}}
\expandafter\def\csname GW251116_232221_PYCBCIFAR\endcsname{\reviewed{\ensuremath{1.0 \times 10^{5}}}}
\expandafter\def\csname GW251117_213833_PYCBCIFAR\endcsname{\reviewed{\ensuremath{1.0 \times 10^{5}}}}

\expandafter\def\csname GW250129_035022_PYCBCSNR\endcsname{\reviewed{\text{--}}}
\expandafter\def\csname GW250129_170803_PYCBCSNR\endcsname{\reviewed{\text{--}}}
\expandafter\def\csname GW250131_031041_PYCBCSNR\endcsname{\reviewed{\ensuremath{8.1}}}
\expandafter\def\csname GW250202_184902_PYCBCSNR\endcsname{\reviewed{\ensuremath{7.9}}}
\expandafter\def\csname GW250204_052240_PYCBCSNR\endcsname{\reviewed{\ensuremath{8.1}}}
\expandafter\def\csname GW250204_055259_PYCBCSNR\endcsname{\reviewed{\ensuremath{10.8}}}
\expandafter\def\csname GW250205_103541_PYCBCSNR\endcsname{\reviewed{\ensuremath{12.5}}}
\expandafter\def\csname GW250205_215215_PYCBCSNR\endcsname{\reviewed{\ensuremath{9.3}}}
\expandafter\def\csname GW250206_212530_PYCBCSNR\endcsname{\reviewed{\text{--}}}
\expandafter\def\csname GW250207_115645_PYCBCSNR\endcsname{\reviewed{\ensuremath{47.3}}}
\expandafter\def\csname GW250207_160944_PYCBCSNR\endcsname{\reviewed{\ensuremath{8.9}}}
\expandafter\def\csname GW250208_035106_PYCBCSNR\endcsname{\reviewed{\text{--}}}
\expandafter\def\csname GW250208_112702_PYCBCSNR\endcsname{\reviewed{\text{--}}}
\expandafter\def\csname GW250209_211438_PYCBCSNR\endcsname{\reviewed{\ensuremath{7.5}}}
\expandafter\def\csname GW250210_123213_PYCBCSNR\endcsname{\reviewed{\text{--}}}
\expandafter\def\csname GW250211_022546_PYCBCSNR\endcsname{\reviewed{\ensuremath{11.4}}}
\expandafter\def\csname GW250211_043543_PYCBCSNR\endcsname{\reviewed{\ensuremath{8.9}}}
\expandafter\def\csname GW250213_151127_PYCBCSNR\endcsname{\reviewed{\ensuremath{10.1}}}
\expandafter\def\csname GW250226_224838_PYCBCSNR\endcsname{\reviewed{\ensuremath{10.6}}}
\expandafter\def\csname GW250227_001245_PYCBCSNR\endcsname{\reviewed{\ensuremath{10.2}}}
\expandafter\def\csname GW250228_013839_PYCBCSNR\endcsname{\reviewed{\ensuremath{8.2}}}
\expandafter\def\csname GW250304_014131_PYCBCSNR\endcsname{\reviewed{\ensuremath{8.4}}}
\expandafter\def\csname GW250304_062245_PYCBCSNR\endcsname{\reviewed{\ensuremath{8.6}}}
\expandafter\def\csname GW250313_022623_PYCBCSNR\endcsname{\reviewed{\ensuremath{8.1}}}
\expandafter\def\csname GW250315_015805_PYCBCSNR\endcsname{\reviewed{\text{--}}}
\expandafter\def\csname GW250319_062536_PYCBCSNR\endcsname{\reviewed{\text{--}}}
\expandafter\def\csname GW250319_125814_PYCBCSNR\endcsname{\reviewed{\ensuremath{7.8}}}
\expandafter\def\csname GW250321_024326_PYCBCSNR\endcsname{\reviewed{\text{--}}}
\expandafter\def\csname GW250326_015406_PYCBCSNR\endcsname{\reviewed{\ensuremath{9.4}}}
\expandafter\def\csname GW250327_015331_PYCBCSNR\endcsname{\reviewed{\ensuremath{8.6}}}
\expandafter\def\csname GW250328_054027_PYCBCSNR\endcsname{\reviewed{\ensuremath{24.6}}}
\expandafter\def\csname GW250331_013448_PYCBCSNR\endcsname{\reviewed{\ensuremath{24.4}}}
\expandafter\def\csname GW250619_203353_PYCBCSNR\endcsname{\reviewed{\text{--}}}
\expandafter\def\csname GW250628_182319_PYCBCSNR\endcsname{\reviewed{\ensuremath{12.8}}}
\expandafter\def\csname GW250629_055036_PYCBCSNR\endcsname{\reviewed{\ensuremath{10.0}}}
\expandafter\def\csname GW250629_121304_PYCBCSNR\endcsname{\reviewed{\ensuremath{8.8}}}
\expandafter\def\csname GW250701_203440_PYCBCSNR\endcsname{\reviewed{\ensuremath{17.2}}}
\expandafter\def\csname GW250701_231746_PYCBCSNR\endcsname{\reviewed{\ensuremath{21.5}}}
\expandafter\def\csname GW250702_133200_PYCBCSNR\endcsname{\reviewed{\ensuremath{8.0}}}
\expandafter\def\csname GW250704_043048_PYCBCSNR\endcsname{\reviewed{\ensuremath{13.3}}}
\expandafter\def\csname GW250704_132820_PYCBCSNR\endcsname{\reviewed{\ensuremath{7.0}}}
\expandafter\def\csname GW250705_162956_PYCBCSNR\endcsname{\reviewed{\ensuremath{10.4}}}
\expandafter\def\csname GW250711_032725_PYCBCSNR\endcsname{\reviewed{\ensuremath{8.0}}}
\expandafter\def\csname GW250711_064646_PYCBCSNR\endcsname{\reviewed{\text{--}}}
\expandafter\def\csname GW250712_142532_PYCBCSNR\endcsname{\reviewed{\ensuremath{10.8}}}
\expandafter\def\csname GW250717_090104_PYCBCSNR\endcsname{\reviewed{\ensuremath{8.1}}}
\expandafter\def\csname GW250725_040944_PYCBCSNR\endcsname{\reviewed{\ensuremath{11.6}}}
\expandafter\def\csname GW250725_042050_PYCBCSNR\endcsname{\reviewed{\ensuremath{9.1}}}
\expandafter\def\csname GW250726_082815_PYCBCSNR\endcsname{\reviewed{\ensuremath{11.9}}}
\expandafter\def\csname GW250727_180329_PYCBCSNR\endcsname{\reviewed{\ensuremath{15.0}}}
\expandafter\def\csname GW250727_200148_PYCBCSNR\endcsname{\reviewed{\ensuremath{12.9}}}
\expandafter\def\csname GW250727_220426_PYCBCSNR\endcsname{\reviewed{\ensuremath{8.4}}}
\expandafter\def\csname GW250802_202512_PYCBCSNR\endcsname{\reviewed{\ensuremath{8.9}}}
\expandafter\def\csname GW250802_223937_PYCBCSNR\endcsname{\reviewed{\ensuremath{7.3}}}
\expandafter\def\csname GW250804_005531_PYCBCSNR\endcsname{\reviewed{\ensuremath{9.1}}}
\expandafter\def\csname GW250805_134908_PYCBCSNR\endcsname{\reviewed{\text{--}}}
\expandafter\def\csname GW250806_074831_PYCBCSNR\endcsname{\reviewed{\ensuremath{8.9}}}
\expandafter\def\csname GW250810_024336_PYCBCSNR\endcsname{\reviewed{\ensuremath{7.0}}}
\expandafter\def\csname GW250810_091103_PYCBCSNR\endcsname{\reviewed{\ensuremath{23.1}}}
\expandafter\def\csname GW250810_142357_PYCBCSNR\endcsname{\reviewed{\ensuremath{12.3}}}
\expandafter\def\csname GW250813_021200_PYCBCSNR\endcsname{\reviewed{\ensuremath{21.6}}}
\expandafter\def\csname GW250815_155141_PYCBCSNR\endcsname{\reviewed{\text{--}}}
\expandafter\def\csname GW250816_090243_PYCBCSNR\endcsname{\reviewed{\ensuremath{7.7}}}
\expandafter\def\csname GW250818_020858_PYCBCSNR\endcsname{\reviewed{\ensuremath{11.1}}}
\expandafter\def\csname GW250827_012757_PYCBCSNR\endcsname{\reviewed{\ensuremath{11.5}}}
\expandafter\def\csname GW250827_224940_PYCBCSNR\endcsname{\reviewed{\ensuremath{11.0}}}
\expandafter\def\csname GW250830_032709_PYCBCSNR\endcsname{\reviewed{\ensuremath{11.5}}}
\expandafter\def\csname GW250830_102418_PYCBCSNR\endcsname{\reviewed{\ensuremath{20.2}}}
\expandafter\def\csname GW250901_185941_PYCBCSNR\endcsname{\reviewed{\ensuremath{9.8}}}
\expandafter\def\csname GW250903_191818_PYCBCSNR\endcsname{\reviewed{\ensuremath{8.0}}}
\expandafter\def\csname GW250904_033307_PYCBCSNR\endcsname{\reviewed{\ensuremath{10.6}}}
\expandafter\def\csname GW250904_102208_PYCBCSNR\endcsname{\reviewed{\ensuremath{12.8}}}
\expandafter\def\csname GW250904_134952_PYCBCSNR\endcsname{\reviewed{\ensuremath{11.7}}}
\expandafter\def\csname GW250906_122359_PYCBCSNR\endcsname{\reviewed{\ensuremath{11.5}}}
\expandafter\def\csname GW250908_143428_PYCBCSNR\endcsname{\reviewed{\ensuremath{8.7}}}
\expandafter\def\csname GW250911_074639_PYCBCSNR\endcsname{\reviewed{\ensuremath{11.5}}}
\expandafter\def\csname GW250912_064008_PYCBCSNR\endcsname{\reviewed{\ensuremath{12.3}}}
\expandafter\def\csname GW250912_200417_PYCBCSNR\endcsname{\reviewed{\ensuremath{9.5}}}
\expandafter\def\csname GW250917_132154_PYCBCSNR\endcsname{\reviewed{\ensuremath{13.5}}}
\expandafter\def\csname GW250926_021111_PYCBCSNR\endcsname{\reviewed{\ensuremath{7.5}}}
\expandafter\def\csname GW250927_152448_PYCBCSNR\endcsname{\reviewed{\ensuremath{10.5}}}
\expandafter\def\csname GW250927_173041_PYCBCSNR\endcsname{\reviewed{\ensuremath{8.8}}}
\expandafter\def\csname GW250929_002732_PYCBCSNR\endcsname{\reviewed{\ensuremath{7.7}}}
\expandafter\def\csname GW250929_024108_PYCBCSNR\endcsname{\reviewed{\ensuremath{7.9}}}
\expandafter\def\csname GW251006_233717_PYCBCSNR\endcsname{\reviewed{\ensuremath{12.0}}}
\expandafter\def\csname GW251007_073016_PYCBCSNR\endcsname{\reviewed{\text{--}}}
\expandafter\def\csname GW251013_024414_PYCBCSNR\endcsname{\reviewed{\ensuremath{11.1}}}
\expandafter\def\csname GW251014_113323_PYCBCSNR\endcsname{\reviewed{\ensuremath{22.5}}}
\expandafter\def\csname GW251016_125505_PYCBCSNR\endcsname{\reviewed{\text{--}}}
\expandafter\def\csname GW251018_152547_PYCBCSNR\endcsname{\reviewed{\ensuremath{12.1}}}
\expandafter\def\csname GW251021_032215_PYCBCSNR\endcsname{\reviewed{\ensuremath{10.3}}}
\expandafter\def\csname GW251026_211605_PYCBCSNR\endcsname{\reviewed{\ensuremath{11.5}}}
\expandafter\def\csname GW251031_185915_PYCBCSNR\endcsname{\reviewed{\ensuremath{13.2}}}
\expandafter\def\csname GW251103_220526_PYCBCSNR\endcsname{\reviewed{\ensuremath{10.0}}}
\expandafter\def\csname GW251105_125919_PYCBCSNR\endcsname{\reviewed{\ensuremath{11.9}}}
\expandafter\def\csname GW251108_103243_PYCBCSNR\endcsname{\reviewed{\ensuremath{11.4}}}
\expandafter\def\csname GW251108_173726_PYCBCSNR\endcsname{\reviewed{\text{--}}}
\expandafter\def\csname GW251108_191328_PYCBCSNR\endcsname{\reviewed{\ensuremath{9.5}}}
\expandafter\def\csname GW251110_054357_PYCBCSNR\endcsname{\reviewed{\ensuremath{8.3}}}
\expandafter\def\csname GW251116_232221_PYCBCSNR\endcsname{\reviewed{\ensuremath{18.3}}}
\expandafter\def\csname GW251117_213833_PYCBCSNR\endcsname{\reviewed{\ensuremath{12.0}}}
\newcommand{\PYCBCSNR}[1]{\csname #1_PYCBCSNR\endcsname}

\expandafter\def\csname GW250129_035022_PYCBCLIVINGSTONSNR\endcsname{\reviewed{\text{--}}}
\expandafter\def\csname GW250129_170803_PYCBCLIVINGSTONSNR\endcsname{\reviewed{\text{--}}}
\expandafter\def\csname GW250131_031041_PYCBCLIVINGSTONSNR\endcsname{\reviewed{\ensuremath{6.2}}}
\expandafter\def\csname GW250202_184902_PYCBCLIVINGSTONSNR\endcsname{\reviewed{\ensuremath{6.1}}}
\expandafter\def\csname GW250204_052240_PYCBCLIVINGSTONSNR\endcsname{\reviewed{\ensuremath{6.5}}}
\expandafter\def\csname GW250204_055259_PYCBCLIVINGSTONSNR\endcsname{\reviewed{\ensuremath{7.4}}}
\expandafter\def\csname GW250205_103541_PYCBCLIVINGSTONSNR\endcsname{\reviewed{\ensuremath{9.6}}}
\expandafter\def\csname GW250205_215215_PYCBCLIVINGSTONSNR\endcsname{\reviewed{\ensuremath{6.0}}}
\expandafter\def\csname GW250206_212530_PYCBCLIVINGSTONSNR\endcsname{\reviewed{\text{--}}}
\expandafter\def\csname GW250207_115645_PYCBCLIVINGSTONSNR\endcsname{\reviewed{\ensuremath{46.5}}}
\expandafter\def\csname GW250207_160944_PYCBCLIVINGSTONSNR\endcsname{\reviewed{\ensuremath{4.9}}}
\expandafter\def\csname GW250208_035106_PYCBCLIVINGSTONSNR\endcsname{\reviewed{\text{--}}}
\expandafter\def\csname GW250208_112702_PYCBCLIVINGSTONSNR\endcsname{\reviewed{\text{--}}}
\expandafter\def\csname GW250209_211438_PYCBCLIVINGSTONSNR\endcsname{\reviewed{\ensuremath{4.3}}}
\expandafter\def\csname GW250210_123213_PYCBCLIVINGSTONSNR\endcsname{\reviewed{\text{--}}}
\expandafter\def\csname GW250211_022546_PYCBCLIVINGSTONSNR\endcsname{\reviewed{\ensuremath{9.7}}}
\expandafter\def\csname GW250211_043543_PYCBCLIVINGSTONSNR\endcsname{\reviewed{\ensuremath{7.3}}}
\expandafter\def\csname GW250213_151127_PYCBCLIVINGSTONSNR\endcsname{\reviewed{\ensuremath{6.5}}}
\expandafter\def\csname GW250226_224838_PYCBCLIVINGSTONSNR\endcsname{\reviewed{\ensuremath{6.1}}}
\expandafter\def\csname GW250227_001245_PYCBCLIVINGSTONSNR\endcsname{\reviewed{\ensuremath{10.2}}}
\expandafter\def\csname GW250228_013839_PYCBCLIVINGSTONSNR\endcsname{\reviewed{\ensuremath{6.2}}}
\expandafter\def\csname GW250304_014131_PYCBCLIVINGSTONSNR\endcsname{\reviewed{\ensuremath{6.3}}}
\expandafter\def\csname GW250304_062245_PYCBCLIVINGSTONSNR\endcsname{\reviewed{\ensuremath{6.7}}}
\expandafter\def\csname GW250313_022623_PYCBCLIVINGSTONSNR\endcsname{\reviewed{\ensuremath{5.0}}}
\expandafter\def\csname GW250315_015805_PYCBCLIVINGSTONSNR\endcsname{\reviewed{\text{--}}}
\expandafter\def\csname GW250319_062536_PYCBCLIVINGSTONSNR\endcsname{\reviewed{\text{--}}}
\expandafter\def\csname GW250319_125814_PYCBCLIVINGSTONSNR\endcsname{\reviewed{\ensuremath{5.5}}}
\expandafter\def\csname GW250321_024326_PYCBCLIVINGSTONSNR\endcsname{\reviewed{\text{--}}}
\expandafter\def\csname GW250326_015406_PYCBCLIVINGSTONSNR\endcsname{\reviewed{\ensuremath{7.7}}}
\expandafter\def\csname GW250327_015331_PYCBCLIVINGSTONSNR\endcsname{\reviewed{\ensuremath{5.9}}}
\expandafter\def\csname GW250328_054027_PYCBCLIVINGSTONSNR\endcsname{\reviewed{\ensuremath{17.9}}}
\expandafter\def\csname GW250331_013448_PYCBCLIVINGSTONSNR\endcsname{\reviewed{\ensuremath{7.7}}}
\expandafter\def\csname GW250619_203353_PYCBCLIVINGSTONSNR\endcsname{\reviewed{\text{--}}}
\expandafter\def\csname GW250628_182319_PYCBCLIVINGSTONSNR\endcsname{\reviewed{\ensuremath{8.8}}}
\expandafter\def\csname GW250629_055036_PYCBCLIVINGSTONSNR\endcsname{\reviewed{\ensuremath{7.4}}}
\expandafter\def\csname GW250629_121304_PYCBCLIVINGSTONSNR\endcsname{\reviewed{\ensuremath{7.4}}}
\expandafter\def\csname GW250701_203440_PYCBCLIVINGSTONSNR\endcsname{\reviewed{\ensuremath{17.2}}}
\expandafter\def\csname GW250701_231746_PYCBCLIVINGSTONSNR\endcsname{\reviewed{\ensuremath{21.5}}}
\expandafter\def\csname GW250702_133200_PYCBCLIVINGSTONSNR\endcsname{\reviewed{\ensuremath{5.3}}}
\expandafter\def\csname GW250704_043048_PYCBCLIVINGSTONSNR\endcsname{\reviewed{\ensuremath{9.3}}}
\expandafter\def\csname GW250704_132820_PYCBCLIVINGSTONSNR\endcsname{\reviewed{\ensuremath{5.0}}}
\expandafter\def\csname GW250705_162956_PYCBCLIVINGSTONSNR\endcsname{\reviewed{\ensuremath{5.4}}}
\expandafter\def\csname GW250711_032725_PYCBCLIVINGSTONSNR\endcsname{\reviewed{\ensuremath{5.0}}}
\expandafter\def\csname GW250711_064646_PYCBCLIVINGSTONSNR\endcsname{\reviewed{\text{--}}}
\expandafter\def\csname GW250712_142532_PYCBCLIVINGSTONSNR\endcsname{\reviewed{\ensuremath{5.6}}}
\expandafter\def\csname GW250717_090104_PYCBCLIVINGSTONSNR\endcsname{\reviewed{\ensuremath{5.2}}}
\expandafter\def\csname GW250725_040944_PYCBCLIVINGSTONSNR\endcsname{\reviewed{\ensuremath{7.2}}}
\expandafter\def\csname GW250725_042050_PYCBCLIVINGSTONSNR\endcsname{\reviewed{\ensuremath{6.7}}}
\expandafter\def\csname GW250726_082815_PYCBCLIVINGSTONSNR\endcsname{\reviewed{\ensuremath{8.0}}}
\expandafter\def\csname GW250727_180329_PYCBCLIVINGSTONSNR\endcsname{\reviewed{\ensuremath{11.9}}}
\expandafter\def\csname GW250727_200148_PYCBCLIVINGSTONSNR\endcsname{\reviewed{\ensuremath{6.8}}}
\expandafter\def\csname GW250727_220426_PYCBCLIVINGSTONSNR\endcsname{\reviewed{\ensuremath{5.1}}}
\expandafter\def\csname GW250802_202512_PYCBCLIVINGSTONSNR\endcsname{\reviewed{\ensuremath{6.0}}}
\expandafter\def\csname GW250802_223937_PYCBCLIVINGSTONSNR\endcsname{\reviewed{\ensuremath{5.7}}}
\expandafter\def\csname GW250804_005531_PYCBCLIVINGSTONSNR\endcsname{\reviewed{\ensuremath{6.7}}}
\expandafter\def\csname GW250805_134908_PYCBCLIVINGSTONSNR\endcsname{\reviewed{\text{--}}}
\expandafter\def\csname GW250806_074831_PYCBCLIVINGSTONSNR\endcsname{\reviewed{\text{--}}}
\expandafter\def\csname GW250810_024336_PYCBCLIVINGSTONSNR\endcsname{\reviewed{\ensuremath{4.5}}}
\expandafter\def\csname GW250810_091103_PYCBCLIVINGSTONSNR\endcsname{\reviewed{\text{--}}}
\expandafter\def\csname GW250810_142357_PYCBCLIVINGSTONSNR\endcsname{\reviewed{\text{--}}}
\expandafter\def\csname GW250813_021200_PYCBCLIVINGSTONSNR\endcsname{\reviewed{\ensuremath{12.5}}}
\expandafter\def\csname GW250815_155141_PYCBCLIVINGSTONSNR\endcsname{\reviewed{\text{--}}}
\expandafter\def\csname GW250816_090243_PYCBCLIVINGSTONSNR\endcsname{\reviewed{\ensuremath{7.7}}}
\expandafter\def\csname GW250818_020858_PYCBCLIVINGSTONSNR\endcsname{\reviewed{\ensuremath{5.4}}}
\expandafter\def\csname GW250827_012757_PYCBCLIVINGSTONSNR\endcsname{\reviewed{\ensuremath{8.0}}}
\expandafter\def\csname GW250827_224940_PYCBCLIVINGSTONSNR\endcsname{\reviewed{\ensuremath{7.5}}}
\expandafter\def\csname GW250830_032709_PYCBCLIVINGSTONSNR\endcsname{\reviewed{\ensuremath{6.5}}}
\expandafter\def\csname GW250830_102418_PYCBCLIVINGSTONSNR\endcsname{\reviewed{\ensuremath{12.4}}}
\expandafter\def\csname GW250901_185941_PYCBCLIVINGSTONSNR\endcsname{\reviewed{\ensuremath{8.1}}}
\expandafter\def\csname GW250903_191818_PYCBCLIVINGSTONSNR\endcsname{\reviewed{\ensuremath{6.3}}}
\expandafter\def\csname GW250904_033307_PYCBCLIVINGSTONSNR\endcsname{\reviewed{\ensuremath{6.9}}}
\expandafter\def\csname GW250904_102208_PYCBCLIVINGSTONSNR\endcsname{\reviewed{\ensuremath{10.2}}}
\expandafter\def\csname GW250904_134952_PYCBCLIVINGSTONSNR\endcsname{\reviewed{\ensuremath{8.4}}}
\expandafter\def\csname GW250906_122359_PYCBCLIVINGSTONSNR\endcsname{\reviewed{\ensuremath{7.4}}}
\expandafter\def\csname GW250908_143428_PYCBCLIVINGSTONSNR\endcsname{\reviewed{\text{--}}}
\expandafter\def\csname GW250911_074639_PYCBCLIVINGSTONSNR\endcsname{\reviewed{\ensuremath{8.9}}}
\expandafter\def\csname GW250912_064008_PYCBCLIVINGSTONSNR\endcsname{\reviewed{\ensuremath{9.4}}}
\expandafter\def\csname GW250912_200417_PYCBCLIVINGSTONSNR\endcsname{\reviewed{\ensuremath{8.7}}}
\expandafter\def\csname GW250917_132154_PYCBCLIVINGSTONSNR\endcsname{\reviewed{\text{--}}}
\expandafter\def\csname GW250926_021111_PYCBCLIVINGSTONSNR\endcsname{\reviewed{\ensuremath{5.5}}}
\expandafter\def\csname GW250927_152448_PYCBCLIVINGSTONSNR\endcsname{\reviewed{\ensuremath{5.3}}}
\expandafter\def\csname GW250927_173041_PYCBCLIVINGSTONSNR\endcsname{\reviewed{\ensuremath{7.7}}}
\expandafter\def\csname GW250929_002732_PYCBCLIVINGSTONSNR\endcsname{\reviewed{\ensuremath{5.4}}}
\expandafter\def\csname GW250929_024108_PYCBCLIVINGSTONSNR\endcsname{\reviewed{\ensuremath{4.4}}}
\expandafter\def\csname GW251006_233717_PYCBCLIVINGSTONSNR\endcsname{\reviewed{\ensuremath{8.8}}}
\expandafter\def\csname GW251007_073016_PYCBCLIVINGSTONSNR\endcsname{\reviewed{\text{--}}}
\expandafter\def\csname GW251013_024414_PYCBCLIVINGSTONSNR\endcsname{\reviewed{\ensuremath{7.0}}}
\expandafter\def\csname GW251014_113323_PYCBCLIVINGSTONSNR\endcsname{\reviewed{\ensuremath{19.5}}}
\expandafter\def\csname GW251016_125505_PYCBCLIVINGSTONSNR\endcsname{\reviewed{\text{--}}}
\expandafter\def\csname GW251018_152547_PYCBCLIVINGSTONSNR\endcsname{\reviewed{\ensuremath{7.9}}}
\expandafter\def\csname GW251021_032215_PYCBCLIVINGSTONSNR\endcsname{\reviewed{\ensuremath{5.7}}}
\expandafter\def\csname GW251026_211605_PYCBCLIVINGSTONSNR\endcsname{\reviewed{\ensuremath{7.2}}}
\expandafter\def\csname GW251031_185915_PYCBCLIVINGSTONSNR\endcsname{\reviewed{\ensuremath{5.8}}}
\expandafter\def\csname GW251103_220526_PYCBCLIVINGSTONSNR\endcsname{\reviewed{\ensuremath{7.2}}}
\expandafter\def\csname GW251105_125919_PYCBCLIVINGSTONSNR\endcsname{\reviewed{\ensuremath{9.8}}}
\expandafter\def\csname GW251108_103243_PYCBCLIVINGSTONSNR\endcsname{\reviewed{\ensuremath{8.2}}}
\expandafter\def\csname GW251108_173726_PYCBCLIVINGSTONSNR\endcsname{\reviewed{\text{--}}}
\expandafter\def\csname GW251108_191328_PYCBCLIVINGSTONSNR\endcsname{\reviewed{\ensuremath{6.5}}}
\expandafter\def\csname GW251110_054357_PYCBCLIVINGSTONSNR\endcsname{\reviewed{\ensuremath{6.1}}}
\expandafter\def\csname GW251116_232221_PYCBCLIVINGSTONSNR\endcsname{\reviewed{\ensuremath{14.5}}}
\expandafter\def\csname GW251117_213833_PYCBCLIVINGSTONSNR\endcsname{\reviewed{\ensuremath{7.9}}}
\newcommand{\PYCBCLIVINGSTONSNR}[1]{\csname #1_PYCBCLIVINGSTONSNR\endcsname}

\expandafter\def\csname GW250129_035022_PYCBCHANFORDSNR\endcsname{\reviewed{\text{--}}}
\expandafter\def\csname GW250129_170803_PYCBCHANFORDSNR\endcsname{\reviewed{\text{--}}}
\expandafter\def\csname GW250131_031041_PYCBCHANFORDSNR\endcsname{\reviewed{\ensuremath{5.2}}}
\expandafter\def\csname GW250202_184902_PYCBCHANFORDSNR\endcsname{\reviewed{\ensuremath{5.1}}}
\expandafter\def\csname GW250204_052240_PYCBCHANFORDSNR\endcsname{\reviewed{\ensuremath{4.9}}}
\expandafter\def\csname GW250204_055259_PYCBCHANFORDSNR\endcsname{\reviewed{\ensuremath{7.9}}}
\expandafter\def\csname GW250205_103541_PYCBCHANFORDSNR\endcsname{\reviewed{\ensuremath{7.9}}}
\expandafter\def\csname GW250205_215215_PYCBCHANFORDSNR\endcsname{\reviewed{\ensuremath{7.2}}}
\expandafter\def\csname GW250206_212530_PYCBCHANFORDSNR\endcsname{\reviewed{\text{--}}}
\expandafter\def\csname GW250207_115645_PYCBCHANFORDSNR\endcsname{\reviewed{\text{--}}}
\expandafter\def\csname GW250207_160944_PYCBCHANFORDSNR\endcsname{\reviewed{\ensuremath{7.5}}}
\expandafter\def\csname GW250208_035106_PYCBCHANFORDSNR\endcsname{\reviewed{\text{--}}}
\expandafter\def\csname GW250208_112702_PYCBCHANFORDSNR\endcsname{\reviewed{\text{--}}}
\expandafter\def\csname GW250209_211438_PYCBCHANFORDSNR\endcsname{\reviewed{\ensuremath{6.1}}}
\expandafter\def\csname GW250210_123213_PYCBCHANFORDSNR\endcsname{\reviewed{\text{--}}}
\expandafter\def\csname GW250211_022546_PYCBCHANFORDSNR\endcsname{\reviewed{\ensuremath{6.0}}}
\expandafter\def\csname GW250211_043543_PYCBCHANFORDSNR\endcsname{\reviewed{\ensuremath{5.2}}}
\expandafter\def\csname GW250213_151127_PYCBCHANFORDSNR\endcsname{\reviewed{\ensuremath{7.7}}}
\expandafter\def\csname GW250226_224838_PYCBCHANFORDSNR\endcsname{\reviewed{\ensuremath{8.6}}}
\expandafter\def\csname GW250227_001245_PYCBCHANFORDSNR\endcsname{\reviewed{\text{--}}}
\expandafter\def\csname GW250228_013839_PYCBCHANFORDSNR\endcsname{\reviewed{\ensuremath{5.4}}}
\expandafter\def\csname GW250304_014131_PYCBCHANFORDSNR\endcsname{\reviewed{\ensuremath{5.6}}}
\expandafter\def\csname GW250304_062245_PYCBCHANFORDSNR\endcsname{\reviewed{\ensuremath{5.5}}}
\expandafter\def\csname GW250313_022623_PYCBCHANFORDSNR\endcsname{\reviewed{\ensuremath{6.4}}}
\expandafter\def\csname GW250315_015805_PYCBCHANFORDSNR\endcsname{\reviewed{\text{--}}}
\expandafter\def\csname GW250319_062536_PYCBCHANFORDSNR\endcsname{\reviewed{\text{--}}}
\expandafter\def\csname GW250319_125814_PYCBCHANFORDSNR\endcsname{\reviewed{\ensuremath{5.5}}}
\expandafter\def\csname GW250321_024326_PYCBCHANFORDSNR\endcsname{\reviewed{\text{--}}}
\expandafter\def\csname GW250326_015406_PYCBCHANFORDSNR\endcsname{\reviewed{\ensuremath{5.4}}}
\expandafter\def\csname GW250327_015331_PYCBCHANFORDSNR\endcsname{\reviewed{\ensuremath{6.2}}}
\expandafter\def\csname GW250328_054027_PYCBCHANFORDSNR\endcsname{\reviewed{\ensuremath{16.9}}}
\expandafter\def\csname GW250331_013448_PYCBCHANFORDSNR\endcsname{\reviewed{\ensuremath{22.5}}}
\expandafter\def\csname GW250619_203353_PYCBCHANFORDSNR\endcsname{\reviewed{\text{--}}}
\expandafter\def\csname GW250628_182319_PYCBCHANFORDSNR\endcsname{\reviewed{\ensuremath{9.3}}}
\expandafter\def\csname GW250629_055036_PYCBCHANFORDSNR\endcsname{\reviewed{\ensuremath{6.7}}}
\expandafter\def\csname GW250629_121304_PYCBCHANFORDSNR\endcsname{\reviewed{\ensuremath{4.8}}}
\expandafter\def\csname GW250701_203440_PYCBCHANFORDSNR\endcsname{\reviewed{\text{--}}}
\expandafter\def\csname GW250701_231746_PYCBCHANFORDSNR\endcsname{\reviewed{\text{--}}}
\expandafter\def\csname GW250702_133200_PYCBCHANFORDSNR\endcsname{\reviewed{\ensuremath{5.9}}}
\expandafter\def\csname GW250704_043048_PYCBCHANFORDSNR\endcsname{\reviewed{\ensuremath{9.5}}}
\expandafter\def\csname GW250704_132820_PYCBCHANFORDSNR\endcsname{\reviewed{\ensuremath{4.8}}}
\expandafter\def\csname GW250705_162956_PYCBCHANFORDSNR\endcsname{\reviewed{\ensuremath{8.9}}}
\expandafter\def\csname GW250711_032725_PYCBCHANFORDSNR\endcsname{\reviewed{\ensuremath{6.3}}}
\expandafter\def\csname GW250711_064646_PYCBCHANFORDSNR\endcsname{\reviewed{\text{--}}}
\expandafter\def\csname GW250712_142532_PYCBCHANFORDSNR\endcsname{\reviewed{\ensuremath{9.3}}}
\expandafter\def\csname GW250717_090104_PYCBCHANFORDSNR\endcsname{\reviewed{\ensuremath{6.2}}}
\expandafter\def\csname GW250725_040944_PYCBCHANFORDSNR\endcsname{\reviewed{\text{--}}}
\expandafter\def\csname GW250725_042050_PYCBCHANFORDSNR\endcsname{\reviewed{\ensuremath{6.1}}}
\expandafter\def\csname GW250726_082815_PYCBCHANFORDSNR\endcsname{\reviewed{\ensuremath{8.8}}}
\expandafter\def\csname GW250727_180329_PYCBCHANFORDSNR\endcsname{\reviewed{\ensuremath{9.0}}}
\expandafter\def\csname GW250727_200148_PYCBCHANFORDSNR\endcsname{\reviewed{\ensuremath{6.4}}}
\expandafter\def\csname GW250727_220426_PYCBCHANFORDSNR\endcsname{\reviewed{\ensuremath{6.7}}}
\expandafter\def\csname GW250802_202512_PYCBCHANFORDSNR\endcsname{\reviewed{\ensuremath{6.6}}}
\expandafter\def\csname GW250802_223937_PYCBCHANFORDSNR\endcsname{\reviewed{\ensuremath{4.4}}}
\expandafter\def\csname GW250804_005531_PYCBCHANFORDSNR\endcsname{\reviewed{\ensuremath{6.1}}}
\expandafter\def\csname GW250805_134908_PYCBCHANFORDSNR\endcsname{\reviewed{\text{--}}}
\expandafter\def\csname GW250806_074831_PYCBCHANFORDSNR\endcsname{\reviewed{\ensuremath{7.8}}}
\expandafter\def\csname GW250810_024336_PYCBCHANFORDSNR\endcsname{\reviewed{\ensuremath{5.4}}}
\expandafter\def\csname GW250810_091103_PYCBCHANFORDSNR\endcsname{\reviewed{\text{--}}}
\expandafter\def\csname GW250810_142357_PYCBCHANFORDSNR\endcsname{\reviewed{\ensuremath{11.4}}}
\expandafter\def\csname GW250813_021200_PYCBCHANFORDSNR\endcsname{\reviewed{\ensuremath{16.7}}}
\expandafter\def\csname GW250815_155141_PYCBCHANFORDSNR\endcsname{\reviewed{\text{--}}}
\expandafter\def\csname GW250816_090243_PYCBCHANFORDSNR\endcsname{\reviewed{\text{--}}}
\expandafter\def\csname GW250818_020858_PYCBCHANFORDSNR\endcsname{\reviewed{\ensuremath{9.7}}}
\expandafter\def\csname GW250827_012757_PYCBCHANFORDSNR\endcsname{\reviewed{\ensuremath{8.2}}}
\expandafter\def\csname GW250827_224940_PYCBCHANFORDSNR\endcsname{\reviewed{\ensuremath{8.1}}}
\expandafter\def\csname GW250830_032709_PYCBCHANFORDSNR\endcsname{\reviewed{\ensuremath{9.6}}}
\expandafter\def\csname GW250830_102418_PYCBCHANFORDSNR\endcsname{\reviewed{\ensuremath{14.7}}}
\expandafter\def\csname GW250901_185941_PYCBCHANFORDSNR\endcsname{\reviewed{\ensuremath{5.6}}}
\expandafter\def\csname GW250903_191818_PYCBCHANFORDSNR\endcsname{\reviewed{\ensuremath{4.9}}}
\expandafter\def\csname GW250904_033307_PYCBCHANFORDSNR\endcsname{\reviewed{\ensuremath{8.1}}}
\expandafter\def\csname GW250904_102208_PYCBCHANFORDSNR\endcsname{\reviewed{\ensuremath{7.8}}}
\expandafter\def\csname GW250904_134952_PYCBCHANFORDSNR\endcsname{\reviewed{\ensuremath{8.1}}}
\expandafter\def\csname GW250906_122359_PYCBCHANFORDSNR\endcsname{\reviewed{\ensuremath{8.8}}}
\expandafter\def\csname GW250908_143428_PYCBCHANFORDSNR\endcsname{\reviewed{\ensuremath{8.7}}}
\expandafter\def\csname GW250911_074639_PYCBCHANFORDSNR\endcsname{\reviewed{\ensuremath{7.2}}}
\expandafter\def\csname GW250912_064008_PYCBCHANFORDSNR\endcsname{\reviewed{\text{--}}}
\expandafter\def\csname GW250912_200417_PYCBCHANFORDSNR\endcsname{\reviewed{\text{--}}}
\expandafter\def\csname GW250917_132154_PYCBCHANFORDSNR\endcsname{\reviewed{\ensuremath{13.5}}}
\expandafter\def\csname GW250926_021111_PYCBCHANFORDSNR\endcsname{\reviewed{\ensuremath{5.0}}}
\expandafter\def\csname GW250927_152448_PYCBCHANFORDSNR\endcsname{\reviewed{\ensuremath{5.4}}}
\expandafter\def\csname GW250927_173041_PYCBCHANFORDSNR\endcsname{\reviewed{\ensuremath{4.1}}}
\expandafter\def\csname GW250929_002732_PYCBCHANFORDSNR\endcsname{\reviewed{\ensuremath{5.6}}}
\expandafter\def\csname GW250929_024108_PYCBCHANFORDSNR\endcsname{\reviewed{\ensuremath{6.6}}}
\expandafter\def\csname GW251006_233717_PYCBCHANFORDSNR\endcsname{\reviewed{\ensuremath{8.2}}}
\expandafter\def\csname GW251007_073016_PYCBCHANFORDSNR\endcsname{\reviewed{\text{--}}}
\expandafter\def\csname GW251013_024414_PYCBCHANFORDSNR\endcsname{\reviewed{\ensuremath{8.6}}}
\expandafter\def\csname GW251014_113323_PYCBCHANFORDSNR\endcsname{\reviewed{\ensuremath{11.2}}}
\expandafter\def\csname GW251016_125505_PYCBCHANFORDSNR\endcsname{\reviewed{\text{--}}}
\expandafter\def\csname GW251018_152547_PYCBCHANFORDSNR\endcsname{\reviewed{\ensuremath{9.2}}}
\expandafter\def\csname GW251021_032215_PYCBCHANFORDSNR\endcsname{\reviewed{\ensuremath{8.6}}}
\expandafter\def\csname GW251026_211605_PYCBCHANFORDSNR\endcsname{\reviewed{\ensuremath{9.0}}}
\expandafter\def\csname GW251031_185915_PYCBCHANFORDSNR\endcsname{\reviewed{\ensuremath{11.8}}}
\expandafter\def\csname GW251103_220526_PYCBCHANFORDSNR\endcsname{\reviewed{\ensuremath{7.0}}}
\expandafter\def\csname GW251105_125919_PYCBCHANFORDSNR\endcsname{\reviewed{\ensuremath{6.9}}}
\expandafter\def\csname GW251108_103243_PYCBCHANFORDSNR\endcsname{\reviewed{\ensuremath{7.9}}}
\expandafter\def\csname GW251108_173726_PYCBCHANFORDSNR\endcsname{\reviewed{\text{--}}}
\expandafter\def\csname GW251108_191328_PYCBCHANFORDSNR\endcsname{\reviewed{\ensuremath{6.9}}}
\expandafter\def\csname GW251110_054357_PYCBCHANFORDSNR\endcsname{\reviewed{\ensuremath{5.6}}}
\expandafter\def\csname GW251116_232221_PYCBCHANFORDSNR\endcsname{\reviewed{\ensuremath{11.2}}}
\expandafter\def\csname GW251117_213833_PYCBCHANFORDSNR\endcsname{\reviewed{\ensuremath{9.1}}}
\newcommand{\PYCBCHANFORDSNR}[1]{\csname #1_PYCBCHANFORDSNR\endcsname}

\expandafter\def\csname GW250129_035022_PYCBCVIRGOSNR\endcsname{\reviewed{\text{--}}}
\expandafter\def\csname GW250129_170803_PYCBCVIRGOSNR\endcsname{\reviewed{\text{--}}}
\expandafter\def\csname GW250131_031041_PYCBCVIRGOSNR\endcsname{\reviewed{\text{--}}}
\expandafter\def\csname GW250202_184902_PYCBCVIRGOSNR\endcsname{\reviewed{\text{--}}}
\expandafter\def\csname GW250204_052240_PYCBCVIRGOSNR\endcsname{\reviewed{\text{--}}}
\expandafter\def\csname GW250204_055259_PYCBCVIRGOSNR\endcsname{\reviewed{\text{--}}}
\expandafter\def\csname GW250205_103541_PYCBCVIRGOSNR\endcsname{\reviewed{\text{--}}}
\expandafter\def\csname GW250205_215215_PYCBCVIRGOSNR\endcsname{\reviewed{\text{--}}}
\expandafter\def\csname GW250206_212530_PYCBCVIRGOSNR\endcsname{\reviewed{\text{--}}}
\expandafter\def\csname GW250207_115645_PYCBCVIRGOSNR\endcsname{\reviewed{\ensuremath{8.4}}}
\expandafter\def\csname GW250207_160944_PYCBCVIRGOSNR\endcsname{\reviewed{\text{--}}}
\expandafter\def\csname GW250208_035106_PYCBCVIRGOSNR\endcsname{\reviewed{\text{--}}}
\expandafter\def\csname GW250208_112702_PYCBCVIRGOSNR\endcsname{\reviewed{\text{--}}}
\expandafter\def\csname GW250209_211438_PYCBCVIRGOSNR\endcsname{\reviewed{\text{--}}}
\expandafter\def\csname GW250210_123213_PYCBCVIRGOSNR\endcsname{\reviewed{\text{--}}}
\expandafter\def\csname GW250211_022546_PYCBCVIRGOSNR\endcsname{\reviewed{\text{--}}}
\expandafter\def\csname GW250211_043543_PYCBCVIRGOSNR\endcsname{\reviewed{\text{--}}}
\expandafter\def\csname GW250213_151127_PYCBCVIRGOSNR\endcsname{\reviewed{\text{--}}}
\expandafter\def\csname GW250226_224838_PYCBCVIRGOSNR\endcsname{\reviewed{\text{--}}}
\expandafter\def\csname GW250227_001245_PYCBCVIRGOSNR\endcsname{\reviewed{\text{--}}}
\expandafter\def\csname GW250228_013839_PYCBCVIRGOSNR\endcsname{\reviewed{\text{--}}}
\expandafter\def\csname GW250304_014131_PYCBCVIRGOSNR\endcsname{\reviewed{\text{--}}}
\expandafter\def\csname GW250304_062245_PYCBCVIRGOSNR\endcsname{\reviewed{\text{--}}}
\expandafter\def\csname GW250313_022623_PYCBCVIRGOSNR\endcsname{\reviewed{\text{--}}}
\expandafter\def\csname GW250315_015805_PYCBCVIRGOSNR\endcsname{\reviewed{\text{--}}}
\expandafter\def\csname GW250319_062536_PYCBCVIRGOSNR\endcsname{\reviewed{\text{--}}}
\expandafter\def\csname GW250319_125814_PYCBCVIRGOSNR\endcsname{\reviewed{\text{--}}}
\expandafter\def\csname GW250321_024326_PYCBCVIRGOSNR\endcsname{\reviewed{\text{--}}}
\expandafter\def\csname GW250326_015406_PYCBCVIRGOSNR\endcsname{\reviewed{\text{--}}}
\expandafter\def\csname GW250327_015331_PYCBCVIRGOSNR\endcsname{\reviewed{\text{--}}}
\expandafter\def\csname GW250328_054027_PYCBCVIRGOSNR\endcsname{\reviewed{\text{--}}}
\expandafter\def\csname GW250331_013448_PYCBCVIRGOSNR\endcsname{\reviewed{\ensuremath{5.6}}}
\expandafter\def\csname GW250619_203353_PYCBCVIRGOSNR\endcsname{\reviewed{\text{--}}}
\expandafter\def\csname GW250628_182319_PYCBCVIRGOSNR\endcsname{\reviewed{\text{--}}}
\expandafter\def\csname GW250629_055036_PYCBCVIRGOSNR\endcsname{\reviewed{\text{--}}}
\expandafter\def\csname GW250629_121304_PYCBCVIRGOSNR\endcsname{\reviewed{\text{--}}}
\expandafter\def\csname GW250701_203440_PYCBCVIRGOSNR\endcsname{\reviewed{\text{--}}}
\expandafter\def\csname GW250701_231746_PYCBCVIRGOSNR\endcsname{\reviewed{\text{--}}}
\expandafter\def\csname GW250702_133200_PYCBCVIRGOSNR\endcsname{\reviewed{\text{--}}}
\expandafter\def\csname GW250704_043048_PYCBCVIRGOSNR\endcsname{\reviewed{\text{--}}}
\expandafter\def\csname GW250704_132820_PYCBCVIRGOSNR\endcsname{\reviewed{\text{--}}}
\expandafter\def\csname GW250705_162956_PYCBCVIRGOSNR\endcsname{\reviewed{\text{--}}}
\expandafter\def\csname GW250711_032725_PYCBCVIRGOSNR\endcsname{\reviewed{\text{--}}}
\expandafter\def\csname GW250711_064646_PYCBCVIRGOSNR\endcsname{\reviewed{\text{--}}}
\expandafter\def\csname GW250712_142532_PYCBCVIRGOSNR\endcsname{\reviewed{\text{--}}}
\expandafter\def\csname GW250717_090104_PYCBCVIRGOSNR\endcsname{\reviewed{\text{--}}}
\expandafter\def\csname GW250725_040944_PYCBCVIRGOSNR\endcsname{\reviewed{\ensuremath{9.0}}}
\expandafter\def\csname GW250725_042050_PYCBCVIRGOSNR\endcsname{\reviewed{\text{--}}}
\expandafter\def\csname GW250726_082815_PYCBCVIRGOSNR\endcsname{\reviewed{\text{--}}}
\expandafter\def\csname GW250727_180329_PYCBCVIRGOSNR\endcsname{\reviewed{\text{--}}}
\expandafter\def\csname GW250727_200148_PYCBCVIRGOSNR\endcsname{\reviewed{\ensuremath{8.8}}}
\expandafter\def\csname GW250727_220426_PYCBCVIRGOSNR\endcsname{\reviewed{\text{--}}}
\expandafter\def\csname GW250802_202512_PYCBCVIRGOSNR\endcsname{\reviewed{\text{--}}}
\expandafter\def\csname GW250802_223937_PYCBCVIRGOSNR\endcsname{\reviewed{\text{--}}}
\expandafter\def\csname GW250804_005531_PYCBCVIRGOSNR\endcsname{\reviewed{\text{--}}}
\expandafter\def\csname GW250805_134908_PYCBCVIRGOSNR\endcsname{\reviewed{\text{--}}}
\expandafter\def\csname GW250806_074831_PYCBCVIRGOSNR\endcsname{\reviewed{\ensuremath{4.3}}}
\expandafter\def\csname GW250810_024336_PYCBCVIRGOSNR\endcsname{\reviewed{\text{--}}}
\expandafter\def\csname GW250810_091103_PYCBCVIRGOSNR\endcsname{\reviewed{\ensuremath{23.1}}}
\expandafter\def\csname GW250810_142357_PYCBCVIRGOSNR\endcsname{\reviewed{\ensuremath{4.5}}}
\expandafter\def\csname GW250813_021200_PYCBCVIRGOSNR\endcsname{\reviewed{\ensuremath{5.2}}}
\expandafter\def\csname GW250815_155141_PYCBCVIRGOSNR\endcsname{\reviewed{\text{--}}}
\expandafter\def\csname GW250816_090243_PYCBCVIRGOSNR\endcsname{\reviewed{\text{--}}}
\expandafter\def\csname GW250818_020858_PYCBCVIRGOSNR\endcsname{\reviewed{\text{--}}}
\expandafter\def\csname GW250827_012757_PYCBCVIRGOSNR\endcsname{\reviewed{\text{--}}}
\expandafter\def\csname GW250827_224940_PYCBCVIRGOSNR\endcsname{\reviewed{\text{--}}}
\expandafter\def\csname GW250830_032709_PYCBCVIRGOSNR\endcsname{\reviewed{\text{--}}}
\expandafter\def\csname GW250830_102418_PYCBCVIRGOSNR\endcsname{\reviewed{\ensuremath{6.2}}}
\expandafter\def\csname GW250901_185941_PYCBCVIRGOSNR\endcsname{\reviewed{\text{--}}}
\expandafter\def\csname GW250903_191818_PYCBCVIRGOSNR\endcsname{\reviewed{\text{--}}}
\expandafter\def\csname GW250904_033307_PYCBCVIRGOSNR\endcsname{\reviewed{\text{--}}}
\expandafter\def\csname GW250904_102208_PYCBCVIRGOSNR\endcsname{\reviewed{\text{--}}}
\expandafter\def\csname GW250904_134952_PYCBCVIRGOSNR\endcsname{\reviewed{\text{--}}}
\expandafter\def\csname GW250906_122359_PYCBCVIRGOSNR\endcsname{\reviewed{\text{--}}}
\expandafter\def\csname GW250908_143428_PYCBCVIRGOSNR\endcsname{\reviewed{\text{--}}}
\expandafter\def\csname GW250911_074639_PYCBCVIRGOSNR\endcsname{\reviewed{\text{--}}}
\expandafter\def\csname GW250912_064008_PYCBCVIRGOSNR\endcsname{\reviewed{\ensuremath{7.9}}}
\expandafter\def\csname GW250912_200417_PYCBCVIRGOSNR\endcsname{\reviewed{\ensuremath{4.0}}}
\expandafter\def\csname GW250917_132154_PYCBCVIRGOSNR\endcsname{\reviewed{\text{--}}}
\expandafter\def\csname GW250926_021111_PYCBCVIRGOSNR\endcsname{\reviewed{\text{--}}}
\expandafter\def\csname GW250927_152448_PYCBCVIRGOSNR\endcsname{\reviewed{\ensuremath{7.2}}}
\expandafter\def\csname GW250927_173041_PYCBCVIRGOSNR\endcsname{\reviewed{\text{--}}}
\expandafter\def\csname GW250929_002732_PYCBCVIRGOSNR\endcsname{\reviewed{\text{--}}}
\expandafter\def\csname GW250929_024108_PYCBCVIRGOSNR\endcsname{\reviewed{\text{--}}}
\expandafter\def\csname GW251006_233717_PYCBCVIRGOSNR\endcsname{\reviewed{\text{--}}}
\expandafter\def\csname GW251007_073016_PYCBCVIRGOSNR\endcsname{\reviewed{\text{--}}}
\expandafter\def\csname GW251013_024414_PYCBCVIRGOSNR\endcsname{\reviewed{\text{--}}}
\expandafter\def\csname GW251014_113323_PYCBCVIRGOSNR\endcsname{\reviewed{\text{--}}}
\expandafter\def\csname GW251016_125505_PYCBCVIRGOSNR\endcsname{\reviewed{\text{--}}}
\expandafter\def\csname GW251018_152547_PYCBCVIRGOSNR\endcsname{\reviewed{\text{--}}}
\expandafter\def\csname GW251021_032215_PYCBCVIRGOSNR\endcsname{\reviewed{\text{--}}}
\expandafter\def\csname GW251026_211605_PYCBCVIRGOSNR\endcsname{\reviewed{\text{--}}}
\expandafter\def\csname GW251031_185915_PYCBCVIRGOSNR\endcsname{\reviewed{\text{--}}}
\expandafter\def\csname GW251103_220526_PYCBCVIRGOSNR\endcsname{\reviewed{\text{--}}}
\expandafter\def\csname GW251105_125919_PYCBCVIRGOSNR\endcsname{\reviewed{\text{--}}}
\expandafter\def\csname GW251108_103243_PYCBCVIRGOSNR\endcsname{\reviewed{\text{--}}}
\expandafter\def\csname GW251108_173726_PYCBCVIRGOSNR\endcsname{\reviewed{\text{--}}}
\expandafter\def\csname GW251108_191328_PYCBCVIRGOSNR\endcsname{\reviewed{\text{--}}}
\expandafter\def\csname GW251110_054357_PYCBCVIRGOSNR\endcsname{\reviewed{\text{--}}}
\expandafter\def\csname GW251116_232221_PYCBCVIRGOSNR\endcsname{\reviewed{\text{--}}}
\expandafter\def\csname GW251117_213833_PYCBCVIRGOSNR\endcsname{\reviewed{\text{--}}}
\newcommand{\PYCBCVIRGOSNR}[1]{\csname #1_PYCBCVIRGOSNR\endcsname}

\expandafter\def\csname GW250129_035022_PYCBCMEETSFARTHRESH\endcsname{\reviewed{}}
\expandafter\def\csname GW250129_170803_PYCBCMEETSFARTHRESH\endcsname{\reviewed{}}
\expandafter\def\csname GW250131_031041_PYCBCMEETSFARTHRESH\endcsname{\reviewed{\it }}
\expandafter\def\csname GW250202_184902_PYCBCMEETSFARTHRESH\endcsname{\reviewed{}}
\expandafter\def\csname GW250204_052240_PYCBCMEETSFARTHRESH\endcsname{\reviewed{\it }}
\expandafter\def\csname GW250204_055259_PYCBCMEETSFARTHRESH\endcsname{\reviewed{}}
\expandafter\def\csname GW250205_103541_PYCBCMEETSFARTHRESH\endcsname{\reviewed{}}
\expandafter\def\csname GW250205_215215_PYCBCMEETSFARTHRESH\endcsname{\reviewed{}}
\expandafter\def\csname GW250206_212530_PYCBCMEETSFARTHRESH\endcsname{\reviewed{}}
\expandafter\def\csname GW250207_115645_PYCBCMEETSFARTHRESH\endcsname{\reviewed{}}
\expandafter\def\csname GW250207_160944_PYCBCMEETSFARTHRESH\endcsname{\reviewed{\it }}
\expandafter\def\csname GW250208_035106_PYCBCMEETSFARTHRESH\endcsname{\reviewed{}}
\expandafter\def\csname GW250208_112702_PYCBCMEETSFARTHRESH\endcsname{\reviewed{}}
\expandafter\def\csname GW250209_211438_PYCBCMEETSFARTHRESH\endcsname{\reviewed{\it }}
\expandafter\def\csname GW250210_123213_PYCBCMEETSFARTHRESH\endcsname{\reviewed{}}
\expandafter\def\csname GW250211_022546_PYCBCMEETSFARTHRESH\endcsname{\reviewed{}}
\expandafter\def\csname GW250211_043543_PYCBCMEETSFARTHRESH\endcsname{\reviewed{}}
\expandafter\def\csname GW250213_151127_PYCBCMEETSFARTHRESH\endcsname{\reviewed{}}
\expandafter\def\csname GW250226_224838_PYCBCMEETSFARTHRESH\endcsname{\reviewed{}}
\expandafter\def\csname GW250227_001245_PYCBCMEETSFARTHRESH\endcsname{\reviewed{}}
\expandafter\def\csname GW250228_013839_PYCBCMEETSFARTHRESH\endcsname{\reviewed{\it }}
\expandafter\def\csname GW250304_014131_PYCBCMEETSFARTHRESH\endcsname{\reviewed{\it }}
\expandafter\def\csname GW250304_062245_PYCBCMEETSFARTHRESH\endcsname{\reviewed{\it }}
\expandafter\def\csname GW250313_022623_PYCBCMEETSFARTHRESH\endcsname{\reviewed{\it }}
\expandafter\def\csname GW250315_015805_PYCBCMEETSFARTHRESH\endcsname{\reviewed{}}
\expandafter\def\csname GW250319_062536_PYCBCMEETSFARTHRESH\endcsname{\reviewed{}}
\expandafter\def\csname GW250319_125814_PYCBCMEETSFARTHRESH\endcsname{\reviewed{\it }}
\expandafter\def\csname GW250321_024326_PYCBCMEETSFARTHRESH\endcsname{\reviewed{}}
\expandafter\def\csname GW250326_015406_PYCBCMEETSFARTHRESH\endcsname{\reviewed{}}
\expandafter\def\csname GW250327_015331_PYCBCMEETSFARTHRESH\endcsname{\reviewed{\it }}
\expandafter\def\csname GW250328_054027_PYCBCMEETSFARTHRESH\endcsname{\reviewed{}}
\expandafter\def\csname GW250331_013448_PYCBCMEETSFARTHRESH\endcsname{\reviewed{}}
\expandafter\def\csname GW250619_203353_PYCBCMEETSFARTHRESH\endcsname{\reviewed{}}
\expandafter\def\csname GW250628_182319_PYCBCMEETSFARTHRESH\endcsname{\reviewed{}}
\expandafter\def\csname GW250629_055036_PYCBCMEETSFARTHRESH\endcsname{\reviewed{\it }}
\expandafter\def\csname GW250629_121304_PYCBCMEETSFARTHRESH\endcsname{\reviewed{}}
\expandafter\def\csname GW250701_203440_PYCBCMEETSFARTHRESH\endcsname{\reviewed{}}
\expandafter\def\csname GW250701_231746_PYCBCMEETSFARTHRESH\endcsname{\reviewed{}}
\expandafter\def\csname GW250702_133200_PYCBCMEETSFARTHRESH\endcsname{\reviewed{\it }}
\expandafter\def\csname GW250704_043048_PYCBCMEETSFARTHRESH\endcsname{\reviewed{}}
\expandafter\def\csname GW250704_132820_PYCBCMEETSFARTHRESH\endcsname{\reviewed{\it }}
\expandafter\def\csname GW250705_162956_PYCBCMEETSFARTHRESH\endcsname{\reviewed{}}
\expandafter\def\csname GW250711_032725_PYCBCMEETSFARTHRESH\endcsname{\reviewed{}}
\expandafter\def\csname GW250711_064646_PYCBCMEETSFARTHRESH\endcsname{\reviewed{}}
\expandafter\def\csname GW250712_142532_PYCBCMEETSFARTHRESH\endcsname{\reviewed{}}
\expandafter\def\csname GW250717_090104_PYCBCMEETSFARTHRESH\endcsname{\reviewed{}}
\expandafter\def\csname GW250725_040944_PYCBCMEETSFARTHRESH\endcsname{\reviewed{}}
\expandafter\def\csname GW250725_042050_PYCBCMEETSFARTHRESH\endcsname{\reviewed{}}
\expandafter\def\csname GW250726_082815_PYCBCMEETSFARTHRESH\endcsname{\reviewed{}}
\expandafter\def\csname GW250727_180329_PYCBCMEETSFARTHRESH\endcsname{\reviewed{}}
\expandafter\def\csname GW250727_200148_PYCBCMEETSFARTHRESH\endcsname{\reviewed{}}
\expandafter\def\csname GW250727_220426_PYCBCMEETSFARTHRESH\endcsname{\reviewed{\it }}
\expandafter\def\csname GW250802_202512_PYCBCMEETSFARTHRESH\endcsname{\reviewed{\it }}
\expandafter\def\csname GW250802_223937_PYCBCMEETSFARTHRESH\endcsname{\reviewed{\it }}
\expandafter\def\csname GW250804_005531_PYCBCMEETSFARTHRESH\endcsname{\reviewed{\it }}
\expandafter\def\csname GW250805_134908_PYCBCMEETSFARTHRESH\endcsname{\reviewed{}}
\expandafter\def\csname GW250806_074831_PYCBCMEETSFARTHRESH\endcsname{\reviewed{\it }}
\expandafter\def\csname GW250810_024336_PYCBCMEETSFARTHRESH\endcsname{\reviewed{\it }}
\expandafter\def\csname GW250810_091103_PYCBCMEETSFARTHRESH\endcsname{\reviewed{\it }}
\expandafter\def\csname GW250810_142357_PYCBCMEETSFARTHRESH\endcsname{\reviewed{}}
\expandafter\def\csname GW250813_021200_PYCBCMEETSFARTHRESH\endcsname{\reviewed{}}
\expandafter\def\csname GW250815_155141_PYCBCMEETSFARTHRESH\endcsname{\reviewed{}}
\expandafter\def\csname GW250816_090243_PYCBCMEETSFARTHRESH\endcsname{\reviewed{\it }}
\expandafter\def\csname GW250818_020858_PYCBCMEETSFARTHRESH\endcsname{\reviewed{}}
\expandafter\def\csname GW250827_012757_PYCBCMEETSFARTHRESH\endcsname{\reviewed{}}
\expandafter\def\csname GW250827_224940_PYCBCMEETSFARTHRESH\endcsname{\reviewed{}}
\expandafter\def\csname GW250830_032709_PYCBCMEETSFARTHRESH\endcsname{\reviewed{}}
\expandafter\def\csname GW250830_102418_PYCBCMEETSFARTHRESH\endcsname{\reviewed{}}
\expandafter\def\csname GW250901_185941_PYCBCMEETSFARTHRESH\endcsname{\reviewed{}}
\expandafter\def\csname GW250903_191818_PYCBCMEETSFARTHRESH\endcsname{\reviewed{\it }}
\expandafter\def\csname GW250904_033307_PYCBCMEETSFARTHRESH\endcsname{\reviewed{}}
\expandafter\def\csname GW250904_102208_PYCBCMEETSFARTHRESH\endcsname{\reviewed{}}
\expandafter\def\csname GW250904_134952_PYCBCMEETSFARTHRESH\endcsname{\reviewed{}}
\expandafter\def\csname GW250906_122359_PYCBCMEETSFARTHRESH\endcsname{\reviewed{}}
\expandafter\def\csname GW250908_143428_PYCBCMEETSFARTHRESH\endcsname{\reviewed{\it }}
\expandafter\def\csname GW250911_074639_PYCBCMEETSFARTHRESH\endcsname{\reviewed{}}
\expandafter\def\csname GW250912_064008_PYCBCMEETSFARTHRESH\endcsname{\reviewed{}}
\expandafter\def\csname GW250912_200417_PYCBCMEETSFARTHRESH\endcsname{\reviewed{\it }}
\expandafter\def\csname GW250917_132154_PYCBCMEETSFARTHRESH\endcsname{\reviewed{}}
\expandafter\def\csname GW250926_021111_PYCBCMEETSFARTHRESH\endcsname{\reviewed{\it }}
\expandafter\def\csname GW250927_152448_PYCBCMEETSFARTHRESH\endcsname{\reviewed{}}
\expandafter\def\csname GW250927_173041_PYCBCMEETSFARTHRESH\endcsname{\reviewed{}}
\expandafter\def\csname GW250929_002732_PYCBCMEETSFARTHRESH\endcsname{\reviewed{\it }}
\expandafter\def\csname GW250929_024108_PYCBCMEETSFARTHRESH\endcsname{\reviewed{\it }}
\expandafter\def\csname GW251006_233717_PYCBCMEETSFARTHRESH\endcsname{\reviewed{}}
\expandafter\def\csname GW251007_073016_PYCBCMEETSFARTHRESH\endcsname{\reviewed{}}
\expandafter\def\csname GW251013_024414_PYCBCMEETSFARTHRESH\endcsname{\reviewed{}}
\expandafter\def\csname GW251014_113323_PYCBCMEETSFARTHRESH\endcsname{\reviewed{}}
\expandafter\def\csname GW251016_125505_PYCBCMEETSFARTHRESH\endcsname{\reviewed{}}
\expandafter\def\csname GW251018_152547_PYCBCMEETSFARTHRESH\endcsname{\reviewed{}}
\expandafter\def\csname GW251021_032215_PYCBCMEETSFARTHRESH\endcsname{\reviewed{}}
\expandafter\def\csname GW251026_211605_PYCBCMEETSFARTHRESH\endcsname{\reviewed{}}
\expandafter\def\csname GW251031_185915_PYCBCMEETSFARTHRESH\endcsname{\reviewed{}}
\expandafter\def\csname GW251103_220526_PYCBCMEETSFARTHRESH\endcsname{\reviewed{}}
\expandafter\def\csname GW251105_125919_PYCBCMEETSFARTHRESH\endcsname{\reviewed{}}
\expandafter\def\csname GW251108_103243_PYCBCMEETSFARTHRESH\endcsname{\reviewed{}}
\expandafter\def\csname GW251108_173726_PYCBCMEETSFARTHRESH\endcsname{\reviewed{}}
\expandafter\def\csname GW251108_191328_PYCBCMEETSFARTHRESH\endcsname{\reviewed{}}
\expandafter\def\csname GW251110_054357_PYCBCMEETSFARTHRESH\endcsname{\reviewed{\it }}
\expandafter\def\csname GW251116_232221_PYCBCMEETSFARTHRESH\endcsname{\reviewed{}}
\expandafter\def\csname GW251117_213833_PYCBCMEETSFARTHRESH\endcsname{\reviewed{}}
\newcommand{\PYCBCMEETSFARTHRESH}[1]{\csname #1_PYCBCMEETSFARTHRESH\endcsname}

\expandafter\def\csname GW250129_035022_MEETSFARTHRESHOLDVETOED\endcsname{\reviewed{}}
\expandafter\def\csname GW250129_170803_MEETSFARTHRESHOLDVETOED\endcsname{\reviewed{}}
\expandafter\def\csname GW250131_031041_MEETSFARTHRESHOLDVETOED\endcsname{\reviewed{}}
\expandafter\def\csname GW250202_184902_MEETSFARTHRESHOLDVETOED\endcsname{\reviewed{}}
\expandafter\def\csname GW250204_052240_MEETSFARTHRESHOLDVETOED\endcsname{\reviewed{}}
\expandafter\def\csname GW250204_055259_MEETSFARTHRESHOLDVETOED\endcsname{\reviewed{}}
\expandafter\def\csname GW250205_103541_MEETSFARTHRESHOLDVETOED\endcsname{\reviewed{}}
\expandafter\def\csname GW250205_215215_MEETSFARTHRESHOLDVETOED\endcsname{\reviewed{}}
\expandafter\def\csname GW250206_212530_MEETSFARTHRESHOLDVETOED\endcsname{\reviewed{}}
\expandafter\def\csname GW250207_115645_MEETSFARTHRESHOLDVETOED\endcsname{\reviewed{}}
\expandafter\def\csname GW250207_160944_MEETSFARTHRESHOLDVETOED\endcsname{\reviewed{}}
\expandafter\def\csname GW250208_035106_MEETSFARTHRESHOLDVETOED\endcsname{\reviewed{}}
\expandafter\def\csname GW250208_112702_MEETSFARTHRESHOLDVETOED\endcsname{\reviewed{}}
\expandafter\def\csname GW250209_211438_MEETSFARTHRESHOLDVETOED\endcsname{\reviewed{}}
\expandafter\def\csname GW250210_123213_MEETSFARTHRESHOLDVETOED\endcsname{\reviewed{$^*$}}
\expandafter\def\csname GW250211_022546_MEETSFARTHRESHOLDVETOED\endcsname{\reviewed{}}
\expandafter\def\csname GW250211_043543_MEETSFARTHRESHOLDVETOED\endcsname{\reviewed{}}
\expandafter\def\csname GW250213_151127_MEETSFARTHRESHOLDVETOED\endcsname{\reviewed{}}
\expandafter\def\csname GW250226_224838_MEETSFARTHRESHOLDVETOED\endcsname{\reviewed{}}
\expandafter\def\csname GW250227_001245_MEETSFARTHRESHOLDVETOED\endcsname{\reviewed{}}
\expandafter\def\csname GW250228_013839_MEETSFARTHRESHOLDVETOED\endcsname{\reviewed{}}
\expandafter\def\csname GW250304_014131_MEETSFARTHRESHOLDVETOED\endcsname{\reviewed{}}
\expandafter\def\csname GW250304_062245_MEETSFARTHRESHOLDVETOED\endcsname{\reviewed{}}
\expandafter\def\csname GW250313_022623_MEETSFARTHRESHOLDVETOED\endcsname{\reviewed{}}
\expandafter\def\csname GW250315_015805_MEETSFARTHRESHOLDVETOED\endcsname{\reviewed{}}
\expandafter\def\csname GW250319_062536_MEETSFARTHRESHOLDVETOED\endcsname{\reviewed{}}
\expandafter\def\csname GW250319_125814_MEETSFARTHRESHOLDVETOED\endcsname{\reviewed{}}
\expandafter\def\csname GW250321_024326_MEETSFARTHRESHOLDVETOED\endcsname{\reviewed{}}
\expandafter\def\csname GW250326_015406_MEETSFARTHRESHOLDVETOED\endcsname{\reviewed{}}
\expandafter\def\csname GW250327_015331_MEETSFARTHRESHOLDVETOED\endcsname{\reviewed{}}
\expandafter\def\csname GW250328_054027_MEETSFARTHRESHOLDVETOED\endcsname{\reviewed{}}
\expandafter\def\csname GW250331_013448_MEETSFARTHRESHOLDVETOED\endcsname{\reviewed{}}
\expandafter\def\csname GW250619_203353_MEETSFARTHRESHOLDVETOED\endcsname{\reviewed{}}
\expandafter\def\csname GW250628_182319_MEETSFARTHRESHOLDVETOED\endcsname{\reviewed{}}
\expandafter\def\csname GW250629_055036_MEETSFARTHRESHOLDVETOED\endcsname{\reviewed{}}
\expandafter\def\csname GW250629_121304_MEETSFARTHRESHOLDVETOED\endcsname{\reviewed{}}
\expandafter\def\csname GW250701_203440_MEETSFARTHRESHOLDVETOED\endcsname{\reviewed{}}
\expandafter\def\csname GW250701_231746_MEETSFARTHRESHOLDVETOED\endcsname{\reviewed{}}
\expandafter\def\csname GW250702_133200_MEETSFARTHRESHOLDVETOED\endcsname{\reviewed{}}
\expandafter\def\csname GW250704_043048_MEETSFARTHRESHOLDVETOED\endcsname{\reviewed{}}
\expandafter\def\csname GW250704_132820_MEETSFARTHRESHOLDVETOED\endcsname{\reviewed{}}
\expandafter\def\csname GW250705_162956_MEETSFARTHRESHOLDVETOED\endcsname{\reviewed{}}
\expandafter\def\csname GW250711_032725_MEETSFARTHRESHOLDVETOED\endcsname{\reviewed{}}
\expandafter\def\csname GW250711_064646_MEETSFARTHRESHOLDVETOED\endcsname{\reviewed{}}
\expandafter\def\csname GW250712_142532_MEETSFARTHRESHOLDVETOED\endcsname{\reviewed{}}
\expandafter\def\csname GW250717_090104_MEETSFARTHRESHOLDVETOED\endcsname{\reviewed{}}
\expandafter\def\csname GW250725_040944_MEETSFARTHRESHOLDVETOED\endcsname{\reviewed{}}
\expandafter\def\csname GW250725_042050_MEETSFARTHRESHOLDVETOED\endcsname{\reviewed{}}
\expandafter\def\csname GW250726_082815_MEETSFARTHRESHOLDVETOED\endcsname{\reviewed{}}
\expandafter\def\csname GW250727_180329_MEETSFARTHRESHOLDVETOED\endcsname{\reviewed{}}
\expandafter\def\csname GW250727_200148_MEETSFARTHRESHOLDVETOED\endcsname{\reviewed{}}
\expandafter\def\csname GW250727_220426_MEETSFARTHRESHOLDVETOED\endcsname{\reviewed{}}
\expandafter\def\csname GW250802_202512_MEETSFARTHRESHOLDVETOED\endcsname{\reviewed{}}
\expandafter\def\csname GW250802_223937_MEETSFARTHRESHOLDVETOED\endcsname{\reviewed{}}
\expandafter\def\csname GW250804_005531_MEETSFARTHRESHOLDVETOED\endcsname{\reviewed{}}
\expandafter\def\csname GW250805_134908_MEETSFARTHRESHOLDVETOED\endcsname{\reviewed{}}
\expandafter\def\csname GW250806_074831_MEETSFARTHRESHOLDVETOED\endcsname{\reviewed{}}
\expandafter\def\csname GW250810_024336_MEETSFARTHRESHOLDVETOED\endcsname{\reviewed{}}
\expandafter\def\csname GW250810_091103_MEETSFARTHRESHOLDVETOED\endcsname{\reviewed{}}
\expandafter\def\csname GW250810_142357_MEETSFARTHRESHOLDVETOED\endcsname{\reviewed{}}
\expandafter\def\csname GW250813_021200_MEETSFARTHRESHOLDVETOED\endcsname{\reviewed{}}
\expandafter\def\csname GW250815_155141_MEETSFARTHRESHOLDVETOED\endcsname{\reviewed{}}
\expandafter\def\csname GW250816_090243_MEETSFARTHRESHOLDVETOED\endcsname{\reviewed{}}
\expandafter\def\csname GW250818_020858_MEETSFARTHRESHOLDVETOED\endcsname{\reviewed{}}
\expandafter\def\csname GW250827_012757_MEETSFARTHRESHOLDVETOED\endcsname{\reviewed{}}
\expandafter\def\csname GW250827_224940_MEETSFARTHRESHOLDVETOED\endcsname{\reviewed{}}
\expandafter\def\csname GW250830_032709_MEETSFARTHRESHOLDVETOED\endcsname{\reviewed{}}
\expandafter\def\csname GW250830_102418_MEETSFARTHRESHOLDVETOED\endcsname{\reviewed{}}
\expandafter\def\csname GW250901_185941_MEETSFARTHRESHOLDVETOED\endcsname{\reviewed{}}
\expandafter\def\csname GW250903_191818_MEETSFARTHRESHOLDVETOED\endcsname{\reviewed{}}
\expandafter\def\csname GW250904_033307_MEETSFARTHRESHOLDVETOED\endcsname{\reviewed{}}
\expandafter\def\csname GW250904_102208_MEETSFARTHRESHOLDVETOED\endcsname{\reviewed{}}
\expandafter\def\csname GW250904_134952_MEETSFARTHRESHOLDVETOED\endcsname{\reviewed{}}
\expandafter\def\csname GW250906_122359_MEETSFARTHRESHOLDVETOED\endcsname{\reviewed{}}
\expandafter\def\csname GW250908_143428_MEETSFARTHRESHOLDVETOED\endcsname{\reviewed{}}
\expandafter\def\csname GW250911_074639_MEETSFARTHRESHOLDVETOED\endcsname{\reviewed{}}
\expandafter\def\csname GW250912_064008_MEETSFARTHRESHOLDVETOED\endcsname{\reviewed{}}
\expandafter\def\csname GW250912_200417_MEETSFARTHRESHOLDVETOED\endcsname{\reviewed{}}
\expandafter\def\csname GW250917_132154_MEETSFARTHRESHOLDVETOED\endcsname{\reviewed{}}
\expandafter\def\csname GW250926_021111_MEETSFARTHRESHOLDVETOED\endcsname{\reviewed{}}
\expandafter\def\csname GW250927_152448_MEETSFARTHRESHOLDVETOED\endcsname{\reviewed{}}
\expandafter\def\csname GW250927_173041_MEETSFARTHRESHOLDVETOED\endcsname{\reviewed{}}
\expandafter\def\csname GW250929_002732_MEETSFARTHRESHOLDVETOED\endcsname{\reviewed{}}
\expandafter\def\csname GW250929_024108_MEETSFARTHRESHOLDVETOED\endcsname{\reviewed{}}
\expandafter\def\csname GW251006_233717_MEETSFARTHRESHOLDVETOED\endcsname{\reviewed{}}
\expandafter\def\csname GW251007_073016_MEETSFARTHRESHOLDVETOED\endcsname{\reviewed{}}
\expandafter\def\csname GW251013_024414_MEETSFARTHRESHOLDVETOED\endcsname{\reviewed{}}
\expandafter\def\csname GW251014_113323_MEETSFARTHRESHOLDVETOED\endcsname{\reviewed{}}
\expandafter\def\csname GW251016_125505_MEETSFARTHRESHOLDVETOED\endcsname{\reviewed{}}
\expandafter\def\csname GW251018_152547_MEETSFARTHRESHOLDVETOED\endcsname{\reviewed{}}
\expandafter\def\csname GW251021_032215_MEETSFARTHRESHOLDVETOED\endcsname{\reviewed{}}
\expandafter\def\csname GW251026_211605_MEETSFARTHRESHOLDVETOED\endcsname{\reviewed{}}
\expandafter\def\csname GW251031_185915_MEETSFARTHRESHOLDVETOED\endcsname{\reviewed{}}
\expandafter\def\csname GW251103_220526_MEETSFARTHRESHOLDVETOED\endcsname{\reviewed{}}
\expandafter\def\csname GW251105_125919_MEETSFARTHRESHOLDVETOED\endcsname{\reviewed{}}
\expandafter\def\csname GW251108_103243_MEETSFARTHRESHOLDVETOED\endcsname{\reviewed{}}
\expandafter\def\csname GW251108_173726_MEETSFARTHRESHOLDVETOED\endcsname{\reviewed{}}
\expandafter\def\csname GW251108_191328_MEETSFARTHRESHOLDVETOED\endcsname{\reviewed{}}
\expandafter\def\csname GW251110_054357_MEETSFARTHRESHOLDVETOED\endcsname{\reviewed{}}
\expandafter\def\csname GW251116_232221_MEETSFARTHRESHOLDVETOED\endcsname{\reviewed{}}
\expandafter\def\csname GW251117_213833_MEETSFARTHRESHOLDVETOED\endcsname{\reviewed{}}
\newcommand{\MEETSFARTHRESHOLDVETOED}[1]{\csname #1_MEETSFARTHRESHOLDVETOED\endcsname}

\DeclareRobustCommand{\ALLPIPESEXPREALINSUBTHRESH}{\reviewed{29}}

\DeclareRobustCommand{\ALLPIPESSUBTHRESHOLDPURITY}{\reviewed{0.022}}

\DeclareRobustCommand{\ALLPIPESPURITYABOVETHRESH}{\reviewed{0.897}}

\DeclareRobustCommand{\ALLPIPESFALSEALARMPERCENTABOVETHRESH}{\reviewed{10}}

\DeclareRobustCommand{\ALLPIPESPURITYSIGNIFICANTUPPER}{\reviewed{0.994}}

\DeclareRobustCommand{\ALLPIPESPURITYSIGNIFICANTLOWER}{\reviewed{0.981}}

\expandafter\def\csname GW230517_044807_FULLNAME\endcsname{\reviewed{GW230517\_044807}}
\expandafter\def\csname GW230518_125908_FULLNAME\endcsname{\reviewed{GW230518\_125908}}
\expandafter\def\csname GW230528_145129_FULLNAME\endcsname{\reviewed{GW230528\_145129}}
\expandafter\def\csname GW230529_181500_FULLNAME\endcsname{\reviewed{GW230529\_181500}}
\expandafter\def\csname GW230531_141100_FULLNAME\endcsname{\reviewed{GW230531\_141100}}
\expandafter\def\csname GW230601_224134_FULLNAME\endcsname{\reviewed{GW230601\_224134}}
\expandafter\def\csname GW230603_174756_FULLNAME\endcsname{\reviewed{GW230603\_174756}}
\expandafter\def\csname GW230605_065343_FULLNAME\endcsname{\reviewed{GW230605\_065343}}
\expandafter\def\csname GW230606_004305_FULLNAME\endcsname{\reviewed{GW230606\_004305}}
\expandafter\def\csname GW230606_024545_FULLNAME\endcsname{\reviewed{GW230606\_024545}}
\expandafter\def\csname GW230606_065320_FULLNAME\endcsname{\reviewed{GW230606\_065320}}
\expandafter\def\csname GW230608_205047_FULLNAME\endcsname{\reviewed{GW230608\_205047}}
\expandafter\def\csname GW230609_010824_FULLNAME\endcsname{\reviewed{GW230609\_010824}}
\expandafter\def\csname GW230609_064958_FULLNAME\endcsname{\reviewed{GW230609\_064958}}
\expandafter\def\csname GW230610_061439_FULLNAME\endcsname{\reviewed{GW230610\_061439}}
\expandafter\def\csname GW230615_160825_FULLNAME\endcsname{\reviewed{GW230615\_160825}}
\expandafter\def\csname GW230618_102550_FULLNAME\endcsname{\reviewed{GW230618\_102550}}
\expandafter\def\csname GW230624_113103_FULLNAME\endcsname{\reviewed{GW230624\_113103}}
\expandafter\def\csname GW230624_214944_FULLNAME\endcsname{\reviewed{GW230624\_214944}}
\expandafter\def\csname GW230625_211655_FULLNAME\endcsname{\reviewed{GW230625\_211655}}
\expandafter\def\csname GW230627_015337_FULLNAME\endcsname{\reviewed{GW230627\_015337}}
\expandafter\def\csname GW230628_231200_FULLNAME\endcsname{\reviewed{GW230628\_231200}}
\expandafter\def\csname GW230630_070659_FULLNAME\endcsname{\reviewed{GW230630\_070659}}
\expandafter\def\csname GW230630_125806_FULLNAME\endcsname{\reviewed{GW230630\_125806}}
\expandafter\def\csname GW230630_234532_FULLNAME\endcsname{\reviewed{GW230630\_234532}}
\expandafter\def\csname GW230702_162025_FULLNAME\endcsname{\reviewed{GW230702\_162025}}
\expandafter\def\csname GW230702_185453_FULLNAME\endcsname{\reviewed{GW230702\_185453}}
\expandafter\def\csname GW230704_021211_FULLNAME\endcsname{\reviewed{GW230704\_021211}}
\expandafter\def\csname GW230704_212616_FULLNAME\endcsname{\reviewed{GW230704\_212616}}
\expandafter\def\csname GW230706_104333_FULLNAME\endcsname{\reviewed{GW230706\_104333}}
\expandafter\def\csname GW230707_124047_FULLNAME\endcsname{\reviewed{GW230707\_124047}}
\expandafter\def\csname GW230708_053705_FULLNAME\endcsname{\reviewed{GW230708\_053705}}
\expandafter\def\csname GW230708_071859_FULLNAME\endcsname{\reviewed{GW230708\_071859}}
\expandafter\def\csname GW230708_230935_FULLNAME\endcsname{\reviewed{GW230708\_230935}}
\expandafter\def\csname GW230709_063445_FULLNAME\endcsname{\reviewed{GW230709\_063445}}
\expandafter\def\csname GW230709_122727_FULLNAME\endcsname{\reviewed{GW230709\_122727}}
\expandafter\def\csname GW230712_090405_FULLNAME\endcsname{\reviewed{GW230712\_090405}}
\expandafter\def\csname GW230717_102139_FULLNAME\endcsname{\reviewed{GW230717\_102139}}
\expandafter\def\csname GW230721_222634_FULLNAME\endcsname{\reviewed{GW230721\_222634}}
\expandafter\def\csname GW230723_084820_FULLNAME\endcsname{\reviewed{GW230723\_084820}}
\expandafter\def\csname GW230723_101834_FULLNAME\endcsname{\reviewed{GW230723\_101834}}
\expandafter\def\csname GW230726_002940_FULLNAME\endcsname{\reviewed{GW230726\_002940}}
\expandafter\def\csname GW230728_083628_FULLNAME\endcsname{\reviewed{GW230728\_083628}}
\expandafter\def\csname GW230729_082317_FULLNAME\endcsname{\reviewed{GW230729\_082317}}
\expandafter\def\csname GW230731_215307_FULLNAME\endcsname{\reviewed{GW230731\_215307}}
\expandafter\def\csname GW230803_033412_FULLNAME\endcsname{\reviewed{GW230803\_033412}}
\expandafter\def\csname GW230805_034249_FULLNAME\endcsname{\reviewed{GW230805\_034249}}
\expandafter\def\csname GW230806_204041_FULLNAME\endcsname{\reviewed{GW230806\_204041}}
\expandafter\def\csname GW230807_205045_FULLNAME\endcsname{\reviewed{GW230807\_205045}}
\expandafter\def\csname GW230811_032116_FULLNAME\endcsname{\reviewed{GW230811\_032116}}
\expandafter\def\csname GW230814_061920_FULLNAME\endcsname{\reviewed{GW230814\_061920}}
\expandafter\def\csname GW230814_230901_FULLNAME\endcsname{\reviewed{GW230814\_230901}}
\expandafter\def\csname GW230817_212349_FULLNAME\endcsname{\reviewed{GW230817\_212349}}
\expandafter\def\csname GW230819_171910_FULLNAME\endcsname{\reviewed{GW230819\_171910}}
\expandafter\def\csname GW230820_212515_FULLNAME\endcsname{\reviewed{GW230820\_212515}}
\expandafter\def\csname GW230822_230337_FULLNAME\endcsname{\reviewed{GW230822\_230337}}
\expandafter\def\csname GW230823_142524_FULLNAME\endcsname{\reviewed{GW230823\_142524}}
\expandafter\def\csname GW230824_033047_FULLNAME\endcsname{\reviewed{GW230824\_033047}}
\expandafter\def\csname GW230824_135331_FULLNAME\endcsname{\reviewed{GW230824\_135331}}
\expandafter\def\csname GW230825_041334_FULLNAME\endcsname{\reviewed{GW230825\_041334}}
\expandafter\def\csname GW230830_064744_FULLNAME\endcsname{\reviewed{GW230830\_064744}}
\expandafter\def\csname GW230831_015414_FULLNAME\endcsname{\reviewed{GW230831\_015414}}
\expandafter\def\csname GW230831_134621_FULLNAME\endcsname{\reviewed{GW230831\_134621}}
\expandafter\def\csname GW230902_122814_FULLNAME\endcsname{\reviewed{GW230902\_122814}}
\expandafter\def\csname GW230902_150325_FULLNAME\endcsname{\reviewed{GW230902\_150325}}
\expandafter\def\csname GW230902_172430_FULLNAME\endcsname{\reviewed{GW230902\_172430}}
\expandafter\def\csname GW230902_224555_FULLNAME\endcsname{\reviewed{GW230902\_224555}}
\expandafter\def\csname GW230904_051013_FULLNAME\endcsname{\reviewed{GW230904\_051013}}
\expandafter\def\csname GW230904_152545_FULLNAME\endcsname{\reviewed{GW230904\_152545}}
\expandafter\def\csname GW230911_195324_FULLNAME\endcsname{\reviewed{GW230911\_195324}}
\expandafter\def\csname GW230914_111401_FULLNAME\endcsname{\reviewed{GW230914\_111401}}
\expandafter\def\csname GW230919_215712_FULLNAME\endcsname{\reviewed{GW230919\_215712}}
\expandafter\def\csname GW230920_064709_FULLNAME\endcsname{\reviewed{GW230920\_064709}}
\expandafter\def\csname GW230920_071124_FULLNAME\endcsname{\reviewed{GW230920\_071124}}
\expandafter\def\csname GW230922_020344_FULLNAME\endcsname{\reviewed{GW230922\_020344}}
\expandafter\def\csname GW230922_040658_FULLNAME\endcsname{\reviewed{GW230922\_040658}}
\expandafter\def\csname GW230924_124453_FULLNAME\endcsname{\reviewed{GW230924\_124453}}
\expandafter\def\csname GW230925_143957_FULLNAME\endcsname{\reviewed{GW230925\_143957}}
\expandafter\def\csname GW230927_043729_FULLNAME\endcsname{\reviewed{GW230927\_043729}}
\expandafter\def\csname GW230927_153832_FULLNAME\endcsname{\reviewed{GW230927\_153832}}
\expandafter\def\csname GW230928_215827_FULLNAME\endcsname{\reviewed{GW230928\_215827}}
\expandafter\def\csname GW230930_110730_FULLNAME\endcsname{\reviewed{GW230930\_110730}}
\expandafter\def\csname GW231001_140220_FULLNAME\endcsname{\reviewed{GW231001\_140220}}
\expandafter\def\csname GW231002_143916_FULLNAME\endcsname{\reviewed{GW231002\_143916}}
\expandafter\def\csname GW231004_232346_FULLNAME\endcsname{\reviewed{GW231004\_232346}}
\expandafter\def\csname GW231005_021030_FULLNAME\endcsname{\reviewed{GW231005\_021030}}
\expandafter\def\csname GW231005_091549_FULLNAME\endcsname{\reviewed{GW231005\_091549}}
\expandafter\def\csname GW231005_144455_FULLNAME\endcsname{\reviewed{GW231005\_144455}}
\expandafter\def\csname GW231007_134720_FULLNAME\endcsname{\reviewed{GW231007\_134720}}
\expandafter\def\csname GW231008_142521_FULLNAME\endcsname{\reviewed{GW231008\_142521}}
\expandafter\def\csname GW231013_135504_FULLNAME\endcsname{\reviewed{GW231013\_135504}}
\expandafter\def\csname GW231014_040532_FULLNAME\endcsname{\reviewed{GW231014\_040532}}
\expandafter\def\csname GW231018_233037_FULLNAME\endcsname{\reviewed{GW231018\_233037}}
\expandafter\def\csname GW231020_142947_FULLNAME\endcsname{\reviewed{GW231020\_142947}}
\expandafter\def\csname GW231024_023603_FULLNAME\endcsname{\reviewed{GW231024\_023603}}
\expandafter\def\csname GW231025_142306_FULLNAME\endcsname{\reviewed{GW231025\_142306}}
\expandafter\def\csname GW231026_130704_FULLNAME\endcsname{\reviewed{GW231026\_130704}}
\expandafter\def\csname GW231028_153006_FULLNAME\endcsname{\reviewed{GW231028\_153006}}
\expandafter\def\csname GW231029_111508_FULLNAME\endcsname{\reviewed{GW231029\_111508}}
\expandafter\def\csname GW231102_052214_FULLNAME\endcsname{\reviewed{GW231102\_052214}}
\expandafter\def\csname GW231102_071736_FULLNAME\endcsname{\reviewed{GW231102\_071736}}
\expandafter\def\csname GW231102_232433_FULLNAME\endcsname{\reviewed{GW231102\_232433}}
\expandafter\def\csname GW231104_133418_FULLNAME\endcsname{\reviewed{GW231104\_133418}}
\expandafter\def\csname GW231108_125142_FULLNAME\endcsname{\reviewed{GW231108\_125142}}
\expandafter\def\csname GW231110_040320_FULLNAME\endcsname{\reviewed{GW231110\_040320}}
\expandafter\def\csname GW231113_062050_FULLNAME\endcsname{\reviewed{GW231113\_062050}}
\expandafter\def\csname GW231113_112825_FULLNAME\endcsname{\reviewed{GW231113\_112825}}
\expandafter\def\csname GW231113_122623_FULLNAME\endcsname{\reviewed{GW231113\_122623}}
\expandafter\def\csname GW231113_150041_FULLNAME\endcsname{\reviewed{GW231113\_150041}}
\expandafter\def\csname GW231113_200417_FULLNAME\endcsname{\reviewed{GW231113\_200417}}
\expandafter\def\csname GW231114_043211_FULLNAME\endcsname{\reviewed{GW231114\_043211}}
\expandafter\def\csname GW231118_005626_FULLNAME\endcsname{\reviewed{GW231118\_005626}}
\expandafter\def\csname GW231118_071402_FULLNAME\endcsname{\reviewed{GW231118\_071402}}
\expandafter\def\csname GW231118_090602_FULLNAME\endcsname{\reviewed{GW231118\_090602}}
\expandafter\def\csname GW231119_075248_FULLNAME\endcsname{\reviewed{GW231119\_075248}}
\expandafter\def\csname GW231120_022103_FULLNAME\endcsname{\reviewed{GW231120\_022103}}
\expandafter\def\csname GW231123_135430_FULLNAME\endcsname{\reviewed{GW231123\_135430}}
\expandafter\def\csname GW231126_010928_FULLNAME\endcsname{\reviewed{GW231126\_010928}}
\expandafter\def\csname GW231127_061546_FULLNAME\endcsname{\reviewed{GW231127\_061546}}
\expandafter\def\csname GW231127_165300_FULLNAME\endcsname{\reviewed{GW231127\_165300}}
\expandafter\def\csname GW231129_081745_FULLNAME\endcsname{\reviewed{GW231129\_081745}}
\expandafter\def\csname GW231204_090648_FULLNAME\endcsname{\reviewed{GW231204\_090648}}
\expandafter\def\csname GW231206_010629_FULLNAME\endcsname{\reviewed{GW231206\_010629}}
\expandafter\def\csname GW231206_233134_FULLNAME\endcsname{\reviewed{GW231206\_233134}}
\expandafter\def\csname GW231206_233901_FULLNAME\endcsname{\reviewed{GW231206\_233901}}
\expandafter\def\csname GW231213_111417_FULLNAME\endcsname{\reviewed{GW231213\_111417}}
\expandafter\def\csname GW231220_173406_FULLNAME\endcsname{\reviewed{GW231220\_173406}}
\expandafter\def\csname GW231221_135041_FULLNAME\endcsname{\reviewed{GW231221\_135041}}
\expandafter\def\csname GW231223_032836_FULLNAME\endcsname{\reviewed{GW231223\_032836}}
\expandafter\def\csname GW231223_075055_FULLNAME\endcsname{\reviewed{GW231223\_075055}}
\expandafter\def\csname GW231223_202619_FULLNAME\endcsname{\reviewed{GW231223\_202619}}
\expandafter\def\csname GW231224_024321_FULLNAME\endcsname{\reviewed{GW231224\_024321}}
\expandafter\def\csname GW231226_101520_FULLNAME\endcsname{\reviewed{GW231226\_101520}}
\expandafter\def\csname GW231230_170116_FULLNAME\endcsname{\reviewed{GW231230\_170116}}
\expandafter\def\csname GW231231_120147_FULLNAME\endcsname{\reviewed{GW231231\_120147}}
\expandafter\def\csname GW231231_154016_FULLNAME\endcsname{\reviewed{GW231231\_154016}}
\expandafter\def\csname GW240104_164932_FULLNAME\endcsname{\reviewed{GW240104\_164932}}
\expandafter\def\csname GW240105_151143_FULLNAME\endcsname{\reviewed{GW240105\_151143}}
\expandafter\def\csname GW240107_013215_FULLNAME\endcsname{\reviewed{GW240107\_013215}}
\expandafter\def\csname GW240109_050431_FULLNAME\endcsname{\reviewed{GW240109\_050431}}

\expandafter\def\csname GW230518_125908_SNAME\endcsname{\reviewed{S230518h}}
\expandafter\def\csname GW230528_145129_SNAME\endcsname{\reviewed{S230528bt}}
\expandafter\def\csname GW230529_181500_SNAME\endcsname{\reviewed{S230529ay}}
\expandafter\def\csname GW230601_224134_SNAME\endcsname{\reviewed{S230601bf}}
\expandafter\def\csname GW230605_065343_SNAME\endcsname{\reviewed{S230605o}}
\expandafter\def\csname GW230606_004305_SNAME\endcsname{\reviewed{S230606d}}
\expandafter\def\csname GW230606_065320_SNAME\endcsname{\reviewed{S230606z}}
\expandafter\def\csname GW230608_205047_SNAME\endcsname{\reviewed{S230608as}}
\expandafter\def\csname GW230609_010824_SNAME\endcsname{\reviewed{S230609a}}
\expandafter\def\csname GW230609_064958_SNAME\endcsname{\reviewed{S230609u}}
\expandafter\def\csname GW230615_160825_SNAME\endcsname{\reviewed{S230615av}}
\expandafter\def\csname GW230618_102550_SNAME\endcsname{\reviewed{S230618y}}
\expandafter\def\csname GW230624_113103_SNAME\endcsname{\reviewed{S230624av}}
\expandafter\def\csname GW230624_214944_SNAME\endcsname{\reviewed{S230624ce}}
\expandafter\def\csname GW230625_211655_SNAME\endcsname{\reviewed{S230625bm}}
\expandafter\def\csname GW230627_015337_SNAME\endcsname{\reviewed{S230627c}}
\expandafter\def\csname GW230628_231200_SNAME\endcsname{\reviewed{S230628ax}}
\expandafter\def\csname GW230630_125806_SNAME\endcsname{\reviewed{S230630am}}
\expandafter\def\csname GW230630_234532_SNAME\endcsname{\reviewed{S230630bq}}
\expandafter\def\csname GW230702_185453_SNAME\endcsname{\reviewed{S230702an}}
\expandafter\def\csname GW230704_021211_SNAME\endcsname{\reviewed{S230704f}}
\expandafter\def\csname GW230704_212616_SNAME\endcsname{\reviewed{S230704bd}}
\expandafter\def\csname GW230706_104333_SNAME\endcsname{\reviewed{S230706ah}}
\expandafter\def\csname GW230707_124047_SNAME\endcsname{\reviewed{S230707ai}}
\expandafter\def\csname GW230708_053705_SNAME\endcsname{\reviewed{S230708t}}
\expandafter\def\csname GW230708_071859_SNAME\endcsname{\reviewed{S230708z}}
\expandafter\def\csname GW230708_230935_SNAME\endcsname{\reviewed{S230708cf}}
\expandafter\def\csname GW230709_063445_SNAME\endcsname{\reviewed{S230709ac}}
\expandafter\def\csname GW230709_122727_SNAME\endcsname{\reviewed{S230709bi}}
\expandafter\def\csname GW230712_090405_SNAME\endcsname{\reviewed{S230712aj}}
\expandafter\def\csname GW230717_102139_SNAME\endcsname{\reviewed{S230717am}}
\expandafter\def\csname GW230721_222634_SNAME\endcsname{\reviewed{S230721aj}}
\expandafter\def\csname GW230723_084820_SNAME\endcsname{\reviewed{S230723z}}
\expandafter\def\csname GW230723_101834_SNAME\endcsname{\reviewed{S230723ac}}
\expandafter\def\csname GW230726_002940_SNAME\endcsname{\reviewed{S230726a}}
\expandafter\def\csname GW230728_083628_SNAME\endcsname{\reviewed{S230728ap}}
\expandafter\def\csname GW230729_082317_SNAME\endcsname{\reviewed{S230729z}}
\expandafter\def\csname GW230731_215307_SNAME\endcsname{\reviewed{S230731an}}
\expandafter\def\csname GW230803_033412_SNAME\endcsname{\reviewed{S230803d}}
\expandafter\def\csname GW230805_034249_SNAME\endcsname{\reviewed{S230805x}}
\expandafter\def\csname GW230806_204041_SNAME\endcsname{\reviewed{S230806ak}}
\expandafter\def\csname GW230807_205045_SNAME\endcsname{\reviewed{S230807f}}
\expandafter\def\csname GW230811_032116_SNAME\endcsname{\reviewed{S230811n}}
\expandafter\def\csname GW230814_061920_SNAME\endcsname{\reviewed{S230814r}}
\expandafter\def\csname GW230814_230901_SNAME\endcsname{\reviewed{S230814ah}}
\expandafter\def\csname GW230817_212349_SNAME\endcsname{\reviewed{S230817ap}}
\expandafter\def\csname GW230819_171910_SNAME\endcsname{\reviewed{S230819ax}}
\expandafter\def\csname GW230820_212515_SNAME\endcsname{\reviewed{S230820bq}}
\expandafter\def\csname GW230822_230337_SNAME\endcsname{\reviewed{S230822bm}}
\expandafter\def\csname GW230823_142524_SNAME\endcsname{\reviewed{S230823bl}}
\expandafter\def\csname GW230824_033047_SNAME\endcsname{\reviewed{S230824r}}
\expandafter\def\csname GW230824_135331_SNAME\endcsname{\reviewed{S230824bp}}
\expandafter\def\csname GW230825_041334_SNAME\endcsname{\reviewed{S230825k}}
\expandafter\def\csname GW230830_064744_SNAME\endcsname{\reviewed{S230830q}}
\expandafter\def\csname GW230831_015414_SNAME\endcsname{\reviewed{S230831e}}
\expandafter\def\csname GW230831_134621_SNAME\endcsname{\reviewed{S230831bn}}
\expandafter\def\csname GW230902_150325_SNAME\endcsname{\reviewed{S230902af}}
\expandafter\def\csname GW230902_172430_SNAME\endcsname{\reviewed{S230902au}}
\expandafter\def\csname GW230902_224555_SNAME\endcsname{\reviewed{S230902bk}}
\expandafter\def\csname GW230904_051013_SNAME\endcsname{\reviewed{S230904n}}
\expandafter\def\csname GW230904_152545_SNAME\endcsname{\reviewed{S230904ao}}
\expandafter\def\csname GW230911_195324_SNAME\endcsname{\reviewed{S230911ae}}
\expandafter\def\csname GW230914_111401_SNAME\endcsname{\reviewed{S230914ak}}
\expandafter\def\csname GW230919_215712_SNAME\endcsname{\reviewed{S230919bj}}
\expandafter\def\csname GW230920_064709_SNAME\endcsname{\reviewed{S230920aj}}
\expandafter\def\csname GW230920_071124_SNAME\endcsname{\reviewed{S230920al}}
\expandafter\def\csname GW230922_020344_SNAME\endcsname{\reviewed{S230922g}}
\expandafter\def\csname GW230922_040658_SNAME\endcsname{\reviewed{S230922q}}
\expandafter\def\csname GW230924_124453_SNAME\endcsname{\reviewed{S230924an}}
\expandafter\def\csname GW230925_143957_SNAME\endcsname{\reviewed{S230925bf}}
\expandafter\def\csname GW230927_043729_SNAME\endcsname{\reviewed{S230927l}}
\expandafter\def\csname GW230927_153832_SNAME\endcsname{\reviewed{S230927be}}
\expandafter\def\csname GW230928_215827_SNAME\endcsname{\reviewed{S230928cb}}
\expandafter\def\csname GW230930_110730_SNAME\endcsname{\reviewed{S230930al}}
\expandafter\def\csname GW231001_140220_SNAME\endcsname{\reviewed{S231001aq}}
\expandafter\def\csname GW231002_143916_SNAME\endcsname{\reviewed{S231002bb}}
\expandafter\def\csname GW231004_232346_SNAME\endcsname{\reviewed{S231004bq}}
\expandafter\def\csname GW231005_021030_SNAME\endcsname{\reviewed{S231005j}}
\expandafter\def\csname GW231005_091549_SNAME\endcsname{\reviewed{S231005ah}}
\expandafter\def\csname GW231007_134720_SNAME\endcsname{\reviewed{S231007w}}
\expandafter\def\csname GW231008_142521_SNAME\endcsname{\reviewed{S231008ap}}
\expandafter\def\csname GW231013_135504_SNAME\endcsname{\reviewed{S231013bq}}
\expandafter\def\csname GW231014_040532_SNAME\endcsname{\reviewed{S231014r}}
\expandafter\def\csname GW231018_233037_SNAME\endcsname{\reviewed{S231018by}}
\expandafter\def\csname GW231020_142947_SNAME\endcsname{\reviewed{S231020ba}}
\expandafter\def\csname GW231024_023603_SNAME\endcsname{\reviewed{S231024d}}
\expandafter\def\csname GW231025_142306_SNAME\endcsname{\reviewed{S231025ap}}
\expandafter\def\csname GW231026_130704_SNAME\endcsname{\reviewed{S231026ab}}
\expandafter\def\csname GW231028_153006_SNAME\endcsname{\reviewed{S231028bg}}
\expandafter\def\csname GW231029_111508_SNAME\endcsname{\reviewed{S231029y}}
\expandafter\def\csname GW231102_052214_SNAME\endcsname{\reviewed{S231102m}}
\expandafter\def\csname GW231102_071736_SNAME\endcsname{\reviewed{S231102w}}
\expandafter\def\csname GW231102_232433_SNAME\endcsname{\reviewed{S231102ci}}
\expandafter\def\csname GW231104_133418_SNAME\endcsname{\reviewed{S231104ac}}
\expandafter\def\csname GW231108_125142_SNAME\endcsname{\reviewed{S231108u}}
\expandafter\def\csname GW231110_040320_SNAME\endcsname{\reviewed{S231110g}}
\expandafter\def\csname GW231113_062050_SNAME\endcsname{\reviewed{S231113aa}}
\expandafter\def\csname GW231113_112825_SNAME\endcsname{\reviewed{S231113az}}
\expandafter\def\csname GW231113_122623_SNAME\endcsname{\reviewed{S231113bb}}
\expandafter\def\csname GW231113_150041_SNAME\endcsname{\reviewed{S231113bm}}
\expandafter\def\csname GW231113_200417_SNAME\endcsname{\reviewed{S231113bw}}
\expandafter\def\csname GW231114_043211_SNAME\endcsname{\reviewed{S231114n}}
\expandafter\def\csname GW231118_005626_SNAME\endcsname{\reviewed{S231118d}}
\expandafter\def\csname GW231118_071402_SNAME\endcsname{\reviewed{S231118ab}}
\expandafter\def\csname GW231118_090602_SNAME\endcsname{\reviewed{S231118an}}
\expandafter\def\csname GW231119_075248_SNAME\endcsname{\reviewed{S231119u}}
\expandafter\def\csname GW231120_022103_SNAME\endcsname{\reviewed{S231120e}}
\expandafter\def\csname GW231123_135430_SNAME\endcsname{\reviewed{S231123cg}}
\expandafter\def\csname GW231126_010928_SNAME\endcsname{\reviewed{S231126c}}
\expandafter\def\csname GW231127_061546_SNAME\endcsname{\reviewed{S231127ag}}
\expandafter\def\csname GW231127_165300_SNAME\endcsname{\reviewed{S231127cg}}
\expandafter\def\csname GW231129_081745_SNAME\endcsname{\reviewed{S231129ac}}
\expandafter\def\csname GW231204_090648_SNAME\endcsname{\reviewed{S231204at}}
\expandafter\def\csname GW231206_010629_SNAME\endcsname{\reviewed{S231206c}}
\expandafter\def\csname GW231206_233134_SNAME\endcsname{\reviewed{S231206ca}}
\expandafter\def\csname GW231206_233901_SNAME\endcsname{\reviewed{S231206cc}}
\expandafter\def\csname GW231213_111417_SNAME\endcsname{\reviewed{S231213ap}}
\expandafter\def\csname GW231220_173406_SNAME\endcsname{\reviewed{S231220ay}}
\expandafter\def\csname GW231221_135041_SNAME\endcsname{\reviewed{S231221ax}}
\expandafter\def\csname GW231223_032836_SNAME\endcsname{\reviewed{S231223j}}
\expandafter\def\csname GW231223_075055_SNAME\endcsname{\reviewed{S231223aa}}
\expandafter\def\csname GW231223_202619_SNAME\endcsname{\reviewed{S231223bg}}
\expandafter\def\csname GW231224_024321_SNAME\endcsname{\reviewed{S231224e}}
\expandafter\def\csname GW231226_101520_SNAME\endcsname{\reviewed{S231226av}}
\expandafter\def\csname GW231230_170116_SNAME\endcsname{\reviewed{S231230ar}}
\expandafter\def\csname GW231231_120147_SNAME\endcsname{\reviewed{S231231af}}
\expandafter\def\csname GW231231_154016_SNAME\endcsname{\reviewed{S231231ag}}
\expandafter\def\csname GW240104_164932_SNAME\endcsname{\reviewed{S240104bl}}
\expandafter\def\csname GW240107_013215_SNAME\endcsname{\reviewed{S240107b}}
\expandafter\def\csname GW240109_050431_SNAME\endcsname{\reviewed{S240109a}}

\expandafter\def\csname GW230517_044807_NNAME\endcsname{\reviewed{GW230517\_044807}}
\expandafter\def\csname GW230518_125908_NNAME\endcsname{\reviewed{GW230518\_125908}}
\expandafter\def\csname GW230528_145129_NNAME\endcsname{\reviewed{GW230528\_145129}}
\expandafter\def\csname GW230529_181500_NNAME\endcsname{\reviewed{GW230529\_181500}}
\expandafter\def\csname GW230531_141100_NNAME\endcsname{\reviewed{GW230531\_141100}}
\expandafter\def\csname GW230601_224134_NNAME\endcsname{\reviewed{GW230601\_224134}}
\expandafter\def\csname GW230603_174756_NNAME\endcsname{\reviewed{GW230603\_174756}}
\expandafter\def\csname GW230605_065343_NNAME\endcsname{\reviewed{GW230605\_065343}}
\expandafter\def\csname GW230606_004305_NNAME\endcsname{\reviewed{GW230606\_004305}}
\expandafter\def\csname GW230606_024545_NNAME\endcsname{\reviewed{GW230606\_024545}}
\expandafter\def\csname GW230606_065320_NNAME\endcsname{\reviewed{GW230606\_065320}}
\expandafter\def\csname GW230608_205047_NNAME\endcsname{\reviewed{GW230608\_205047}}
\expandafter\def\csname GW230609_010824_NNAME\endcsname{\reviewed{GW230609\_010824}}
\expandafter\def\csname GW230609_064958_NNAME\endcsname{\reviewed{GW230609\_064958}}
\expandafter\def\csname GW230610_061439_NNAME\endcsname{\reviewed{GW230610\_061439}}
\expandafter\def\csname GW230615_160825_NNAME\endcsname{\reviewed{GW230615\_160825}}
\expandafter\def\csname GW230618_102550_NNAME\endcsname{\reviewed{GW230618\_102550}}
\expandafter\def\csname GW230624_113103_NNAME\endcsname{\reviewed{GW230624\_113103}}
\expandafter\def\csname GW230624_214944_NNAME\endcsname{\reviewed{GW230624\_214944}}
\expandafter\def\csname GW230625_211655_NNAME\endcsname{\reviewed{GW230625\_211655}}
\expandafter\def\csname GW230627_015337_NNAME\endcsname{\reviewed{GW230627\_015337}}
\expandafter\def\csname GW230628_231200_NNAME\endcsname{\reviewed{GW230628\_231200}}
\expandafter\def\csname GW230630_070659_NNAME\endcsname{\reviewed{GW230630\_070659}}
\expandafter\def\csname GW230630_125806_NNAME\endcsname{\reviewed{GW230630\_125806}}
\expandafter\def\csname GW230630_234532_NNAME\endcsname{\reviewed{GW230630\_234532}}
\expandafter\def\csname GW230702_162025_NNAME\endcsname{\reviewed{GW230702\_162025}}
\expandafter\def\csname GW230702_185453_NNAME\endcsname{\reviewed{GW230702\_185453}}
\expandafter\def\csname GW230704_021211_NNAME\endcsname{\reviewed{GW230704\_021211}}
\expandafter\def\csname GW230704_212616_NNAME\endcsname{\reviewed{GW230704\_212616}}
\expandafter\def\csname GW230706_104333_NNAME\endcsname{\reviewed{GW230706\_104333}}
\expandafter\def\csname GW230707_124047_NNAME\endcsname{\reviewed{GW230707\_124047}}
\expandafter\def\csname GW230708_053705_NNAME\endcsname{\reviewed{GW230708\_053705}}
\expandafter\def\csname GW230708_071859_NNAME\endcsname{\reviewed{GW230708\_071859}}
\expandafter\def\csname GW230708_230935_NNAME\endcsname{\reviewed{GW230708\_230935}}
\expandafter\def\csname GW230709_063445_NNAME\endcsname{\reviewed{GW230709\_063445}}
\expandafter\def\csname GW230709_122727_NNAME\endcsname{\reviewed{GW230709\_122727}}
\expandafter\def\csname GW230712_090405_NNAME\endcsname{\reviewed{GW230712\_090405}}
\expandafter\def\csname GW230717_102139_NNAME\endcsname{\reviewed{GW230717\_102139}}
\expandafter\def\csname GW230721_222634_NNAME\endcsname{\reviewed{GW230721\_222634}}
\expandafter\def\csname GW230723_084820_NNAME\endcsname{\reviewed{GW230723\_084820}}
\expandafter\def\csname GW230723_101834_NNAME\endcsname{\reviewed{GW230723\_101834}}
\expandafter\def\csname GW230726_002940_NNAME\endcsname{\reviewed{GW230726\_002940}}
\expandafter\def\csname GW230728_083628_NNAME\endcsname{\reviewed{GW230728\_083628}}
\expandafter\def\csname GW230729_082317_NNAME\endcsname{\reviewed{GW230729\_082317}}
\expandafter\def\csname GW230731_215307_NNAME\endcsname{\reviewed{GW230731\_215307}}
\expandafter\def\csname GW230803_033412_NNAME\endcsname{\reviewed{GW230803\_033412}}
\expandafter\def\csname GW230805_034249_NNAME\endcsname{\reviewed{GW230805\_034249}}
\expandafter\def\csname GW230806_204041_NNAME\endcsname{\reviewed{GW230806\_204041}}
\expandafter\def\csname GW230807_205045_NNAME\endcsname{\reviewed{GW230807\_205045}}
\expandafter\def\csname GW230811_032116_NNAME\endcsname{\reviewed{GW230811\_032116}}
\expandafter\def\csname GW230814_061920_NNAME\endcsname{\reviewed{GW230814\_061920}}
\expandafter\def\csname GW230814_230901_NNAME\endcsname{\reviewed{GW230814\_230901}}
\expandafter\def\csname GW230817_212349_NNAME\endcsname{\reviewed{GW230817\_212349}}
\expandafter\def\csname GW230819_171910_NNAME\endcsname{\reviewed{GW230819\_171910}}
\expandafter\def\csname GW230820_212515_NNAME\endcsname{\reviewed{GW230820\_212515}}
\expandafter\def\csname GW230822_230337_NNAME\endcsname{\reviewed{GW230822\_230337}}
\expandafter\def\csname GW230823_142524_NNAME\endcsname{\reviewed{GW230823\_142524}}
\expandafter\def\csname GW230824_033047_NNAME\endcsname{\reviewed{GW230824\_033047}}
\expandafter\def\csname GW230824_135331_NNAME\endcsname{\reviewed{GW230824\_135331}}
\expandafter\def\csname GW230825_041334_NNAME\endcsname{\reviewed{GW230825\_041334}}
\expandafter\def\csname GW230830_064744_NNAME\endcsname{\reviewed{GW230830\_064744}}
\expandafter\def\csname GW230831_015414_NNAME\endcsname{\reviewed{GW230831\_015414}}
\expandafter\def\csname GW230831_134621_NNAME\endcsname{\reviewed{GW230831\_134621}}
\expandafter\def\csname GW230902_122814_NNAME\endcsname{\reviewed{GW230902\_122814}}
\expandafter\def\csname GW230902_150325_NNAME\endcsname{\reviewed{GW230902\_150325}}
\expandafter\def\csname GW230902_172430_NNAME\endcsname{\reviewed{GW230902\_172430}}
\expandafter\def\csname GW230902_224555_NNAME\endcsname{\reviewed{GW230902\_224555}}
\expandafter\def\csname GW230904_051013_NNAME\endcsname{\reviewed{GW230904\_051013}}
\expandafter\def\csname GW230904_152545_NNAME\endcsname{\reviewed{GW230904\_152545}}
\expandafter\def\csname GW230911_195324_NNAME\endcsname{\reviewed{GW230911\_195324}}
\expandafter\def\csname GW230914_111401_NNAME\endcsname{\reviewed{GW230914\_111401}}
\expandafter\def\csname GW230919_215712_NNAME\endcsname{\reviewed{GW230919\_215712}}
\expandafter\def\csname GW230920_064709_NNAME\endcsname{\reviewed{GW230920\_064709}}
\expandafter\def\csname GW230920_071124_NNAME\endcsname{\reviewed{GW230920\_071124}}
\expandafter\def\csname GW230922_020344_NNAME\endcsname{\reviewed{GW230922\_020344}}
\expandafter\def\csname GW230922_040658_NNAME\endcsname{\reviewed{GW230922\_040658}}
\expandafter\def\csname GW230924_124453_NNAME\endcsname{\reviewed{GW230924\_124453}}
\expandafter\def\csname GW230925_143957_NNAME\endcsname{\reviewed{GW230925\_143957}}
\expandafter\def\csname GW230927_043729_NNAME\endcsname{\reviewed{GW230927\_043729}}
\expandafter\def\csname GW230927_153832_NNAME\endcsname{\reviewed{GW230927\_153832}}
\expandafter\def\csname GW230928_215827_NNAME\endcsname{\reviewed{GW230928\_215827}}
\expandafter\def\csname GW230930_110730_NNAME\endcsname{\reviewed{GW230930\_110730}}
\expandafter\def\csname GW231001_140220_NNAME\endcsname{\reviewed{GW231001\_140220}}
\expandafter\def\csname GW231002_143916_NNAME\endcsname{\reviewed{GW231002\_143916}}
\expandafter\def\csname GW231004_232346_NNAME\endcsname{\reviewed{GW231004\_232346}}
\expandafter\def\csname GW231005_021030_NNAME\endcsname{\reviewed{GW231005\_021030}}
\expandafter\def\csname GW231005_091549_NNAME\endcsname{\reviewed{GW231005\_091549}}
\expandafter\def\csname GW231005_144455_NNAME\endcsname{\reviewed{GW231005\_144455}}
\expandafter\def\csname GW231007_134720_NNAME\endcsname{\reviewed{GW231007\_134720}}
\expandafter\def\csname GW231008_142521_NNAME\endcsname{\reviewed{GW231008\_142521}}
\expandafter\def\csname GW231013_135504_NNAME\endcsname{\reviewed{GW231013\_135504}}
\expandafter\def\csname GW231014_040532_NNAME\endcsname{\reviewed{GW231014\_040532}}
\expandafter\def\csname GW231018_233037_NNAME\endcsname{\reviewed{GW231018\_233037}}
\expandafter\def\csname GW231020_142947_NNAME\endcsname{\reviewed{GW231020\_142947}}
\expandafter\def\csname GW231024_023603_NNAME\endcsname{\reviewed{GW231024\_023603}}
\expandafter\def\csname GW231025_142306_NNAME\endcsname{\reviewed{GW231025\_142306}}
\expandafter\def\csname GW231026_130704_NNAME\endcsname{\reviewed{GW231026\_130704}}
\expandafter\def\csname GW231028_153006_NNAME\endcsname{\reviewed{GW231028\_153006}}
\expandafter\def\csname GW231029_111508_NNAME\endcsname{\reviewed{GW231029\_111508}}
\expandafter\def\csname GW231102_052214_NNAME\endcsname{\reviewed{GW231102\_052214}}
\expandafter\def\csname GW231102_071736_NNAME\endcsname{\reviewed{GW231102\_071736}}
\expandafter\def\csname GW231102_232433_NNAME\endcsname{\reviewed{GW231102\_232433}}
\expandafter\def\csname GW231104_133418_NNAME\endcsname{\reviewed{GW231104\_133418}}
\expandafter\def\csname GW231108_125142_NNAME\endcsname{\reviewed{GW231108\_125142}}
\expandafter\def\csname GW231110_040320_NNAME\endcsname{\reviewed{GW231110\_040320}}
\expandafter\def\csname GW231113_062050_NNAME\endcsname{\reviewed{GW231113\_062050}}
\expandafter\def\csname GW231113_112825_NNAME\endcsname{\reviewed{GW231113\_112825}}
\expandafter\def\csname GW231113_122623_NNAME\endcsname{\reviewed{GW231113\_122623}}
\expandafter\def\csname GW231113_150041_NNAME\endcsname{\reviewed{GW231113\_150041}}
\expandafter\def\csname GW231113_200417_NNAME\endcsname{\reviewed{GW231113\_200417}}
\expandafter\def\csname GW231114_043211_NNAME\endcsname{\reviewed{GW231114\_043211}}
\expandafter\def\csname GW231118_005626_NNAME\endcsname{\reviewed{GW231118\_005626}}
\expandafter\def\csname GW231118_071402_NNAME\endcsname{\reviewed{GW231118\_071402}}
\expandafter\def\csname GW231118_090602_NNAME\endcsname{\reviewed{GW231118\_090602}}
\expandafter\def\csname GW231119_075248_NNAME\endcsname{\reviewed{GW231119\_075248}}
\expandafter\def\csname GW231120_022103_NNAME\endcsname{\reviewed{GW231120\_022103}}
\expandafter\def\csname GW231123_135430_NNAME\endcsname{\reviewed{GW231123\_135430}}
\expandafter\def\csname GW231126_010928_NNAME\endcsname{\reviewed{GW231126\_010928}}
\expandafter\def\csname GW231127_061546_NNAME\endcsname{\reviewed{GW231127\_061546}}
\expandafter\def\csname GW231127_165300_NNAME\endcsname{\reviewed{GW231127\_165300}}
\expandafter\def\csname GW231129_081745_NNAME\endcsname{\reviewed{GW231129\_081745}}
\expandafter\def\csname GW231204_090648_NNAME\endcsname{\reviewed{GW231204\_090648}}
\expandafter\def\csname GW231206_010629_NNAME\endcsname{\reviewed{GW231206\_010629}}
\expandafter\def\csname GW231206_233134_NNAME\endcsname{\reviewed{GW231206\_233134}}
\expandafter\def\csname GW231206_233901_NNAME\endcsname{\reviewed{GW231206\_233901}}
\expandafter\def\csname GW231213_111417_NNAME\endcsname{\reviewed{GW231213\_111417}}
\expandafter\def\csname GW231220_173406_NNAME\endcsname{\reviewed{GW231220\_173406}}
\expandafter\def\csname GW231221_135041_NNAME\endcsname{\reviewed{GW231221\_135041}}
\expandafter\def\csname GW231223_032836_NNAME\endcsname{\reviewed{GW231223\_032836}}
\expandafter\def\csname GW231223_075055_NNAME\endcsname{\reviewed{GW231223\_075055}}
\expandafter\def\csname GW231223_202619_NNAME\endcsname{\reviewed{GW231223\_202619}}
\expandafter\def\csname GW231224_024321_NNAME\endcsname{\reviewed{GW231224\_024321}}
\expandafter\def\csname GW231226_101520_NNAME\endcsname{\reviewed{GW231226\_101520}}
\expandafter\def\csname GW231230_170116_NNAME\endcsname{\reviewed{GW231230\_170116}}
\expandafter\def\csname GW231231_120147_NNAME\endcsname{\reviewed{GW231231\_120147}}
\expandafter\def\csname GW231231_154016_NNAME\endcsname{\reviewed{GW231231\_154016}}
\expandafter\def\csname GW240104_164932_NNAME\endcsname{\reviewed{GW240104\_164932}}
\expandafter\def\csname GW240105_151143_NNAME\endcsname{\reviewed{GW240105\_151143}}
\expandafter\def\csname GW240107_013215_NNAME\endcsname{\reviewed{GW240107\_013215}}
\expandafter\def\csname GW240109_050431_NNAME\endcsname{\reviewed{GW240109\_050431}}

\expandafter\def\csname GW230517_044807_MINIMALNAME\endcsname{\reviewed{GW230517}}
\expandafter\def\csname GW230518_125908_MINIMALNAME\endcsname{\reviewed{GW230518}}
\expandafter\def\csname GW230528_145129_MINIMALNAME\endcsname{\reviewed{GW230528}}
\expandafter\def\csname GW230529_181500_MINIMALNAME\endcsname{\reviewed{GW230529}}
\expandafter\def\csname GW230531_141100_MINIMALNAME\endcsname{\reviewed{GW230531}}
\expandafter\def\csname GW230601_224134_MINIMALNAME\endcsname{\reviewed{GW230601}}
\expandafter\def\csname GW230603_174756_MINIMALNAME\endcsname{\reviewed{GW230603}}
\expandafter\def\csname GW230605_065343_MINIMALNAME\endcsname{\reviewed{GW230605}}
\expandafter\def\csname GW230606_004305_MINIMALNAME\endcsname{\reviewed{GW230606\_00}}
\expandafter\def\csname GW230606_024545_MINIMALNAME\endcsname{\reviewed{GW230606\_02}}
\expandafter\def\csname GW230606_065320_MINIMALNAME\endcsname{\reviewed{GW230606\_06}}
\expandafter\def\csname GW230608_205047_MINIMALNAME\endcsname{\reviewed{GW230608}}
\expandafter\def\csname GW230609_010824_MINIMALNAME\endcsname{\reviewed{GW230609\_01}}
\expandafter\def\csname GW230609_064958_MINIMALNAME\endcsname{\reviewed{GW230609\_06}}
\expandafter\def\csname GW230610_061439_MINIMALNAME\endcsname{\reviewed{GW230610}}
\expandafter\def\csname GW230615_160825_MINIMALNAME\endcsname{\reviewed{GW230615}}
\expandafter\def\csname GW230618_102550_MINIMALNAME\endcsname{\reviewed{GW230618}}
\expandafter\def\csname GW230624_113103_MINIMALNAME\endcsname{\reviewed{GW230624\_11}}
\expandafter\def\csname GW230624_214944_MINIMALNAME\endcsname{\reviewed{GW230624\_21}}
\expandafter\def\csname GW230625_211655_MINIMALNAME\endcsname{\reviewed{GW230625}}
\expandafter\def\csname GW230627_015337_MINIMALNAME\endcsname{\reviewed{GW230627}}
\expandafter\def\csname GW230628_231200_MINIMALNAME\endcsname{\reviewed{GW230628}}
\expandafter\def\csname GW230630_070659_MINIMALNAME\endcsname{\reviewed{GW230630\_07}}
\expandafter\def\csname GW230630_125806_MINIMALNAME\endcsname{\reviewed{GW230630\_12}}
\expandafter\def\csname GW230630_234532_MINIMALNAME\endcsname{\reviewed{GW230630\_23}}
\expandafter\def\csname GW230702_162025_MINIMALNAME\endcsname{\reviewed{GW230702\_16}}
\expandafter\def\csname GW230702_185453_MINIMALNAME\endcsname{\reviewed{GW230702\_18}}
\expandafter\def\csname GW230704_021211_MINIMALNAME\endcsname{\reviewed{GW230704\_02}}
\expandafter\def\csname GW230704_212616_MINIMALNAME\endcsname{\reviewed{GW230704\_21}}
\expandafter\def\csname GW230706_104333_MINIMALNAME\endcsname{\reviewed{GW230706}}
\expandafter\def\csname GW230707_124047_MINIMALNAME\endcsname{\reviewed{GW230707}}
\expandafter\def\csname GW230708_053705_MINIMALNAME\endcsname{\reviewed{GW230708\_05}}
\expandafter\def\csname GW230708_071859_MINIMALNAME\endcsname{\reviewed{GW230708\_07}}
\expandafter\def\csname GW230708_230935_MINIMALNAME\endcsname{\reviewed{GW230708\_23}}
\expandafter\def\csname GW230709_063445_MINIMALNAME\endcsname{\reviewed{GW230709\_06}}
\expandafter\def\csname GW230709_122727_MINIMALNAME\endcsname{\reviewed{GW230709\_12}}
\expandafter\def\csname GW230712_090405_MINIMALNAME\endcsname{\reviewed{GW230712}}
\expandafter\def\csname GW230717_102139_MINIMALNAME\endcsname{\reviewed{GW230717}}
\expandafter\def\csname GW230721_222634_MINIMALNAME\endcsname{\reviewed{GW230721}}
\expandafter\def\csname GW230723_084820_MINIMALNAME\endcsname{\reviewed{GW230723\_08}}
\expandafter\def\csname GW230723_101834_MINIMALNAME\endcsname{\reviewed{GW230723\_10}}
\expandafter\def\csname GW230726_002940_MINIMALNAME\endcsname{\reviewed{GW230726}}
\expandafter\def\csname GW230728_083628_MINIMALNAME\endcsname{\reviewed{GW230728}}
\expandafter\def\csname GW230729_082317_MINIMALNAME\endcsname{\reviewed{GW230729}}
\expandafter\def\csname GW230731_215307_MINIMALNAME\endcsname{\reviewed{GW230731}}
\expandafter\def\csname GW230803_033412_MINIMALNAME\endcsname{\reviewed{GW230803}}
\expandafter\def\csname GW230805_034249_MINIMALNAME\endcsname{\reviewed{GW230805}}
\expandafter\def\csname GW230806_204041_MINIMALNAME\endcsname{\reviewed{GW230806}}
\expandafter\def\csname GW230807_205045_MINIMALNAME\endcsname{\reviewed{GW230807}}
\expandafter\def\csname GW230811_032116_MINIMALNAME\endcsname{\reviewed{GW230811}}
\expandafter\def\csname GW230814_061920_MINIMALNAME\endcsname{\reviewed{GW230814\_06}}
\expandafter\def\csname GW230814_230901_MINIMALNAME\endcsname{\reviewed{GW230814\_23}}
\expandafter\def\csname GW230817_212349_MINIMALNAME\endcsname{\reviewed{GW230817}}
\expandafter\def\csname GW230819_171910_MINIMALNAME\endcsname{\reviewed{GW230819}}
\expandafter\def\csname GW230820_212515_MINIMALNAME\endcsname{\reviewed{GW230820}}
\expandafter\def\csname GW230822_230337_MINIMALNAME\endcsname{\reviewed{GW230822}}
\expandafter\def\csname GW230823_142524_MINIMALNAME\endcsname{\reviewed{GW230823}}
\expandafter\def\csname GW230824_033047_MINIMALNAME\endcsname{\reviewed{GW230824\_03}}
\expandafter\def\csname GW230824_135331_MINIMALNAME\endcsname{\reviewed{GW230824\_13}}
\expandafter\def\csname GW230825_041334_MINIMALNAME\endcsname{\reviewed{GW230825}}
\expandafter\def\csname GW230830_064744_MINIMALNAME\endcsname{\reviewed{GW230830}}
\expandafter\def\csname GW230831_015414_MINIMALNAME\endcsname{\reviewed{GW230831\_01}}
\expandafter\def\csname GW230831_134621_MINIMALNAME\endcsname{\reviewed{GW230831\_13}}
\expandafter\def\csname GW230902_122814_MINIMALNAME\endcsname{\reviewed{GW230902\_12}}
\expandafter\def\csname GW230902_150325_MINIMALNAME\endcsname{\reviewed{GW230902\_15}}
\expandafter\def\csname GW230902_172430_MINIMALNAME\endcsname{\reviewed{GW230902\_17}}
\expandafter\def\csname GW230902_224555_MINIMALNAME\endcsname{\reviewed{GW230902\_22}}
\expandafter\def\csname GW230904_051013_MINIMALNAME\endcsname{\reviewed{GW230904\_05}}
\expandafter\def\csname GW230904_152545_MINIMALNAME\endcsname{\reviewed{GW230904\_15}}
\expandafter\def\csname GW230911_195324_MINIMALNAME\endcsname{\reviewed{GW230911}}
\expandafter\def\csname GW230914_111401_MINIMALNAME\endcsname{\reviewed{GW230914}}
\expandafter\def\csname GW230919_215712_MINIMALNAME\endcsname{\reviewed{GW230919}}
\expandafter\def\csname GW230920_064709_MINIMALNAME\endcsname{\reviewed{GW230920\_06}}
\expandafter\def\csname GW230920_071124_MINIMALNAME\endcsname{\reviewed{GW230920\_07}}
\expandafter\def\csname GW230922_020344_MINIMALNAME\endcsname{\reviewed{GW230922\_02}}
\expandafter\def\csname GW230922_040658_MINIMALNAME\endcsname{\reviewed{GW230922\_04}}
\expandafter\def\csname GW230924_124453_MINIMALNAME\endcsname{\reviewed{GW230924}}
\expandafter\def\csname GW230925_143957_MINIMALNAME\endcsname{\reviewed{GW230925}}
\expandafter\def\csname GW230927_043729_MINIMALNAME\endcsname{\reviewed{GW230927\_04}}
\expandafter\def\csname GW230927_153832_MINIMALNAME\endcsname{\reviewed{GW230927\_15}}
\expandafter\def\csname GW230928_215827_MINIMALNAME\endcsname{\reviewed{GW230928}}
\expandafter\def\csname GW230930_110730_MINIMALNAME\endcsname{\reviewed{GW230930}}
\expandafter\def\csname GW231001_140220_MINIMALNAME\endcsname{\reviewed{GW231001}}
\expandafter\def\csname GW231002_143916_MINIMALNAME\endcsname{\reviewed{GW231002}}
\expandafter\def\csname GW231004_232346_MINIMALNAME\endcsname{\reviewed{GW231004}}
\expandafter\def\csname GW231005_021030_MINIMALNAME\endcsname{\reviewed{GW231005\_02}}
\expandafter\def\csname GW231005_091549_MINIMALNAME\endcsname{\reviewed{GW231005\_09}}
\expandafter\def\csname GW231005_144455_MINIMALNAME\endcsname{\reviewed{GW231005\_14}}
\expandafter\def\csname GW231007_134720_MINIMALNAME\endcsname{\reviewed{GW231007}}
\expandafter\def\csname GW231008_142521_MINIMALNAME\endcsname{\reviewed{GW231008}}
\expandafter\def\csname GW231013_135504_MINIMALNAME\endcsname{\reviewed{GW231013}}
\expandafter\def\csname GW231014_040532_MINIMALNAME\endcsname{\reviewed{GW231014}}
\expandafter\def\csname GW231018_233037_MINIMALNAME\endcsname{\reviewed{GW231018}}
\expandafter\def\csname GW231020_142947_MINIMALNAME\endcsname{\reviewed{GW231020}}
\expandafter\def\csname GW231024_023603_MINIMALNAME\endcsname{\reviewed{GW231024}}
\expandafter\def\csname GW231025_142306_MINIMALNAME\endcsname{\reviewed{GW231025}}
\expandafter\def\csname GW231026_130704_MINIMALNAME\endcsname{\reviewed{GW231026}}
\expandafter\def\csname GW231028_153006_MINIMALNAME\endcsname{\reviewed{GW231028}}
\expandafter\def\csname GW231029_111508_MINIMALNAME\endcsname{\reviewed{GW231029}}
\expandafter\def\csname GW231102_052214_MINIMALNAME\endcsname{\reviewed{GW231102\_05}}
\expandafter\def\csname GW231102_071736_MINIMALNAME\endcsname{\reviewed{GW231102\_07}}
\expandafter\def\csname GW231102_232433_MINIMALNAME\endcsname{\reviewed{GW231102\_23}}
\expandafter\def\csname GW231104_133418_MINIMALNAME\endcsname{\reviewed{GW231104}}
\expandafter\def\csname GW231108_125142_MINIMALNAME\endcsname{\reviewed{GW231108}}
\expandafter\def\csname GW231110_040320_MINIMALNAME\endcsname{\reviewed{GW231110}}
\expandafter\def\csname GW231113_062050_MINIMALNAME\endcsname{\reviewed{GW231113\_06}}
\expandafter\def\csname GW231113_112825_MINIMALNAME\endcsname{\reviewed{GW231113\_11}}
\expandafter\def\csname GW231113_122623_MINIMALNAME\endcsname{\reviewed{GW231113\_12}}
\expandafter\def\csname GW231113_150041_MINIMALNAME\endcsname{\reviewed{GW231113\_15}}
\expandafter\def\csname GW231113_200417_MINIMALNAME\endcsname{\reviewed{GW231113\_20}}
\expandafter\def\csname GW231114_043211_MINIMALNAME\endcsname{\reviewed{GW231114}}
\expandafter\def\csname GW231118_005626_MINIMALNAME\endcsname{\reviewed{GW231118\_00}}
\expandafter\def\csname GW231118_071402_MINIMALNAME\endcsname{\reviewed{GW231118\_07}}
\expandafter\def\csname GW231118_090602_MINIMALNAME\endcsname{\reviewed{GW231118\_09}}
\expandafter\def\csname GW231119_075248_MINIMALNAME\endcsname{\reviewed{GW231119}}
\expandafter\def\csname GW231120_022103_MINIMALNAME\endcsname{\reviewed{GW231120}}
\expandafter\def\csname GW231123_135430_MINIMALNAME\endcsname{\reviewed{GW231123}}
\expandafter\def\csname GW231126_010928_MINIMALNAME\endcsname{\reviewed{GW231126}}
\expandafter\def\csname GW231127_061546_MINIMALNAME\endcsname{\reviewed{GW231127\_06}}
\expandafter\def\csname GW231127_165300_MINIMALNAME\endcsname{\reviewed{GW231127\_16}}
\expandafter\def\csname GW231129_081745_MINIMALNAME\endcsname{\reviewed{GW231129}}
\expandafter\def\csname GW231204_090648_MINIMALNAME\endcsname{\reviewed{GW231204}}
\expandafter\def\csname GW231206_010629_MINIMALNAME\endcsname{\reviewed{GW231206\_01}}
\expandafter\def\csname GW231206_233134_MINIMALNAME\endcsname{\reviewed{GW231206\_2331}}
\expandafter\def\csname GW231206_233901_MINIMALNAME\endcsname{\reviewed{GW231206\_2339}}
\expandafter\def\csname GW231213_111417_MINIMALNAME\endcsname{\reviewed{GW231213}}
\expandafter\def\csname GW231220_173406_MINIMALNAME\endcsname{\reviewed{GW231220}}
\expandafter\def\csname GW231221_135041_MINIMALNAME\endcsname{\reviewed{GW231221}}
\expandafter\def\csname GW231223_032836_MINIMALNAME\endcsname{\reviewed{GW231223\_03}}
\expandafter\def\csname GW231223_075055_MINIMALNAME\endcsname{\reviewed{GW231223\_07}}
\expandafter\def\csname GW231223_202619_MINIMALNAME\endcsname{\reviewed{GW231223\_20}}
\expandafter\def\csname GW231224_024321_MINIMALNAME\endcsname{\reviewed{GW231224}}
\expandafter\def\csname GW231226_101520_MINIMALNAME\endcsname{\reviewed{GW231226}}
\expandafter\def\csname GW231230_170116_MINIMALNAME\endcsname{\reviewed{GW231230}}
\expandafter\def\csname GW231231_120147_MINIMALNAME\endcsname{\reviewed{GW231231\_12}}
\expandafter\def\csname GW231231_154016_MINIMALNAME\endcsname{\reviewed{GW231231\_15}}
\expandafter\def\csname GW240104_164932_MINIMALNAME\endcsname{\reviewed{GW240104}}
\expandafter\def\csname GW240105_151143_MINIMALNAME\endcsname{\reviewed{GW240105}}
\expandafter\def\csname GW240107_013215_MINIMALNAME\endcsname{\reviewed{GW240107}}
\expandafter\def\csname GW240109_050431_MINIMALNAME\endcsname{\reviewed{GW240109}}

\expandafter\def\csname GW230517_044807_NAME\endcsname{\reviewed{GW230517_044807}}
\expandafter\def\csname GW230518_125908_NAME\endcsname{\reviewed{GW230518_125908}}
\expandafter\def\csname GW230528_145129_NAME\endcsname{\reviewed{GW230528_145129}}
\expandafter\def\csname GW230529_181500_NAME\endcsname{\reviewed{GW230529_181500}}
\expandafter\def\csname GW230531_141100_NAME\endcsname{\reviewed{GW230531_141100}}
\expandafter\def\csname GW230601_224134_NAME\endcsname{\reviewed{GW230601_224134}}
\expandafter\def\csname GW230603_174756_NAME\endcsname{\reviewed{GW230603_174756}}
\expandafter\def\csname GW230605_065343_NAME\endcsname{\reviewed{GW230605_065343}}
\expandafter\def\csname GW230606_004305_NAME\endcsname{\reviewed{GW230606_004305}}
\expandafter\def\csname GW230606_024545_NAME\endcsname{\reviewed{GW230606_024545}}
\expandafter\def\csname GW230606_065320_NAME\endcsname{\reviewed{GW230606_065320}}
\expandafter\def\csname GW230608_205047_NAME\endcsname{\reviewed{GW230608_205047}}
\expandafter\def\csname GW230609_010824_NAME\endcsname{\reviewed{GW230609_010824}}
\expandafter\def\csname GW230609_064958_NAME\endcsname{\reviewed{GW230609_064958}}
\expandafter\def\csname GW230610_061439_NAME\endcsname{\reviewed{GW230610_061439}}
\expandafter\def\csname GW230615_160825_NAME\endcsname{\reviewed{GW230615_160825}}
\expandafter\def\csname GW230618_102550_NAME\endcsname{\reviewed{GW230618_102550}}
\expandafter\def\csname GW230624_113103_NAME\endcsname{\reviewed{GW230624_113103}}
\expandafter\def\csname GW230624_214944_NAME\endcsname{\reviewed{GW230624_214944}}
\expandafter\def\csname GW230625_211655_NAME\endcsname{\reviewed{GW230625_211655}}
\expandafter\def\csname GW230627_015337_NAME\endcsname{\reviewed{GW230627_015337}}
\expandafter\def\csname GW230628_231200_NAME\endcsname{\reviewed{GW230628_231200}}
\expandafter\def\csname GW230630_070659_NAME\endcsname{\reviewed{GW230630_070659}}
\expandafter\def\csname GW230630_125806_NAME\endcsname{\reviewed{GW230630_125806}}
\expandafter\def\csname GW230630_234532_NAME\endcsname{\reviewed{GW230630_234532}}
\expandafter\def\csname GW230702_162025_NAME\endcsname{\reviewed{GW230702_162025}}
\expandafter\def\csname GW230702_185453_NAME\endcsname{\reviewed{GW230702_185453}}
\expandafter\def\csname GW230704_021211_NAME\endcsname{\reviewed{GW230704_021211}}
\expandafter\def\csname GW230704_212616_NAME\endcsname{\reviewed{GW230704_212616}}
\expandafter\def\csname GW230706_104333_NAME\endcsname{\reviewed{GW230706_104333}}
\expandafter\def\csname GW230707_124047_NAME\endcsname{\reviewed{GW230707_124047}}
\expandafter\def\csname GW230708_053705_NAME\endcsname{\reviewed{GW230708_053705}}
\expandafter\def\csname GW230708_071859_NAME\endcsname{\reviewed{GW230708_071859}}
\expandafter\def\csname GW230708_230935_NAME\endcsname{\reviewed{GW230708_230935}}
\expandafter\def\csname GW230709_063445_NAME\endcsname{\reviewed{GW230709_063445}}
\expandafter\def\csname GW230709_122727_NAME\endcsname{\reviewed{GW230709_122727}}
\expandafter\def\csname GW230712_090405_NAME\endcsname{\reviewed{GW230712_090405}}
\expandafter\def\csname GW230717_102139_NAME\endcsname{\reviewed{GW230717_102139}}
\expandafter\def\csname GW230721_222634_NAME\endcsname{\reviewed{GW230721_222634}}
\expandafter\def\csname GW230723_084820_NAME\endcsname{\reviewed{GW230723_084820}}
\expandafter\def\csname GW230723_101834_NAME\endcsname{\reviewed{GW230723_101834}}
\expandafter\def\csname GW230726_002940_NAME\endcsname{\reviewed{GW230726_002940}}
\expandafter\def\csname GW230728_083628_NAME\endcsname{\reviewed{GW230728_083628}}
\expandafter\def\csname GW230729_082317_NAME\endcsname{\reviewed{GW230729_082317}}
\expandafter\def\csname GW230731_215307_NAME\endcsname{\reviewed{GW230731_215307}}
\expandafter\def\csname GW230803_033412_NAME\endcsname{\reviewed{GW230803_033412}}
\expandafter\def\csname GW230805_034249_NAME\endcsname{\reviewed{GW230805_034249}}
\expandafter\def\csname GW230806_204041_NAME\endcsname{\reviewed{GW230806_204041}}
\expandafter\def\csname GW230807_205045_NAME\endcsname{\reviewed{GW230807_205045}}
\expandafter\def\csname GW230811_032116_NAME\endcsname{\reviewed{GW230811_032116}}
\expandafter\def\csname GW230814_061920_NAME\endcsname{\reviewed{GW230814_061920}}
\expandafter\def\csname GW230814_230901_NAME\endcsname{\reviewed{GW230814_230901}}
\expandafter\def\csname GW230817_212349_NAME\endcsname{\reviewed{GW230817_212349}}
\expandafter\def\csname GW230819_171910_NAME\endcsname{\reviewed{GW230819_171910}}
\expandafter\def\csname GW230820_212515_NAME\endcsname{\reviewed{GW230820_212515}}
\expandafter\def\csname GW230822_230337_NAME\endcsname{\reviewed{GW230822_230337}}
\expandafter\def\csname GW230823_142524_NAME\endcsname{\reviewed{GW230823_142524}}
\expandafter\def\csname GW230824_033047_NAME\endcsname{\reviewed{GW230824_033047}}
\expandafter\def\csname GW230824_135331_NAME\endcsname{\reviewed{GW230824_135331}}
\expandafter\def\csname GW230825_041334_NAME\endcsname{\reviewed{GW230825_041334}}
\expandafter\def\csname GW230830_064744_NAME\endcsname{\reviewed{GW230830_064744}}
\expandafter\def\csname GW230831_015414_NAME\endcsname{\reviewed{GW230831_015414}}
\expandafter\def\csname GW230831_134621_NAME\endcsname{\reviewed{GW230831_134621}}
\expandafter\def\csname GW230902_122814_NAME\endcsname{\reviewed{GW230902_122814}}
\expandafter\def\csname GW230902_150325_NAME\endcsname{\reviewed{GW230902_150325}}
\expandafter\def\csname GW230902_172430_NAME\endcsname{\reviewed{GW230902_172430}}
\expandafter\def\csname GW230902_224555_NAME\endcsname{\reviewed{GW230902_224555}}
\expandafter\def\csname GW230904_051013_NAME\endcsname{\reviewed{GW230904_051013}}
\expandafter\def\csname GW230904_152545_NAME\endcsname{\reviewed{GW230904_152545}}
\expandafter\def\csname GW230911_195324_NAME\endcsname{\reviewed{GW230911_195324}}
\expandafter\def\csname GW230914_111401_NAME\endcsname{\reviewed{GW230914_111401}}
\expandafter\def\csname GW230919_215712_NAME\endcsname{\reviewed{GW230919_215712}}
\expandafter\def\csname GW230920_064709_NAME\endcsname{\reviewed{GW230920_064709}}
\expandafter\def\csname GW230920_071124_NAME\endcsname{\reviewed{GW230920_071124}}
\expandafter\def\csname GW230922_020344_NAME\endcsname{\reviewed{GW230922_020344}}
\expandafter\def\csname GW230922_040658_NAME\endcsname{\reviewed{GW230922_040658}}
\expandafter\def\csname GW230924_124453_NAME\endcsname{\reviewed{GW230924_124453}}
\expandafter\def\csname GW230925_143957_NAME\endcsname{\reviewed{GW230925_143957}}
\expandafter\def\csname GW230927_043729_NAME\endcsname{\reviewed{GW230927_043729}}
\expandafter\def\csname GW230927_153832_NAME\endcsname{\reviewed{GW230927_153832}}
\expandafter\def\csname GW230928_215827_NAME\endcsname{\reviewed{GW230928_215827}}
\expandafter\def\csname GW230930_110730_NAME\endcsname{\reviewed{GW230930_110730}}
\expandafter\def\csname GW231001_140220_NAME\endcsname{\reviewed{GW231001_140220}}
\expandafter\def\csname GW231002_143916_NAME\endcsname{\reviewed{GW231002_143916}}
\expandafter\def\csname GW231004_232346_NAME\endcsname{\reviewed{GW231004_232346}}
\expandafter\def\csname GW231005_021030_NAME\endcsname{\reviewed{GW231005_021030}}
\expandafter\def\csname GW231005_091549_NAME\endcsname{\reviewed{GW231005_091549}}
\expandafter\def\csname GW231005_144455_NAME\endcsname{\reviewed{GW231005_144455}}
\expandafter\def\csname GW231007_134720_NAME\endcsname{\reviewed{GW231007_134720}}
\expandafter\def\csname GW231008_142521_NAME\endcsname{\reviewed{GW231008_142521}}
\expandafter\def\csname GW231013_135504_NAME\endcsname{\reviewed{GW231013_135504}}
\expandafter\def\csname GW231014_040532_NAME\endcsname{\reviewed{GW231014_040532}}
\expandafter\def\csname GW231018_233037_NAME\endcsname{\reviewed{GW231018_233037}}
\expandafter\def\csname GW231020_142947_NAME\endcsname{\reviewed{GW231020_142947}}
\expandafter\def\csname GW231024_023603_NAME\endcsname{\reviewed{GW231024_023603}}
\expandafter\def\csname GW231025_142306_NAME\endcsname{\reviewed{GW231025_142306}}
\expandafter\def\csname GW231026_130704_NAME\endcsname{\reviewed{GW231026_130704}}
\expandafter\def\csname GW231028_153006_NAME\endcsname{\reviewed{GW231028_153006}}
\expandafter\def\csname GW231029_111508_NAME\endcsname{\reviewed{GW231029_111508}}
\expandafter\def\csname GW231102_052214_NAME\endcsname{\reviewed{GW231102_052214}}
\expandafter\def\csname GW231102_071736_NAME\endcsname{\reviewed{GW231102_071736}}
\expandafter\def\csname GW231102_232433_NAME\endcsname{\reviewed{GW231102_232433}}
\expandafter\def\csname GW231104_133418_NAME\endcsname{\reviewed{GW231104_133418}}
\expandafter\def\csname GW231108_125142_NAME\endcsname{\reviewed{GW231108_125142}}
\expandafter\def\csname GW231110_040320_NAME\endcsname{\reviewed{GW231110_040320}}
\expandafter\def\csname GW231113_062050_NAME\endcsname{\reviewed{GW231113_062050}}
\expandafter\def\csname GW231113_112825_NAME\endcsname{\reviewed{GW231113_112825}}
\expandafter\def\csname GW231113_122623_NAME\endcsname{\reviewed{GW231113_122623}}
\expandafter\def\csname GW231113_150041_NAME\endcsname{\reviewed{GW231113_150041}}
\expandafter\def\csname GW231113_200417_NAME\endcsname{\reviewed{GW231113_200417}}
\expandafter\def\csname GW231114_043211_NAME\endcsname{\reviewed{GW231114_043211}}
\expandafter\def\csname GW231118_005626_NAME\endcsname{\reviewed{GW231118_005626}}
\expandafter\def\csname GW231118_071402_NAME\endcsname{\reviewed{GW231118_071402}}
\expandafter\def\csname GW231118_090602_NAME\endcsname{\reviewed{GW231118_090602}}
\expandafter\def\csname GW231119_075248_NAME\endcsname{\reviewed{GW231119_075248}}
\expandafter\def\csname GW231120_022103_NAME\endcsname{\reviewed{GW231120_022103}}
\expandafter\def\csname GW231123_135430_NAME\endcsname{\reviewed{GW231123_135430}}
\expandafter\def\csname GW231126_010928_NAME\endcsname{\reviewed{GW231126_010928}}
\expandafter\def\csname GW231127_061546_NAME\endcsname{\reviewed{GW231127_061546}}
\expandafter\def\csname GW231127_165300_NAME\endcsname{\reviewed{GW231127_165300}}
\expandafter\def\csname GW231129_081745_NAME\endcsname{\reviewed{GW231129_081745}}
\expandafter\def\csname GW231204_090648_NAME\endcsname{\reviewed{GW231204_090648}}
\expandafter\def\csname GW231206_010629_NAME\endcsname{\reviewed{GW231206_010629}}
\expandafter\def\csname GW231206_233134_NAME\endcsname{\reviewed{GW231206_233134}}
\expandafter\def\csname GW231206_233901_NAME\endcsname{\reviewed{GW231206_233901}}
\expandafter\def\csname GW231213_111417_NAME\endcsname{\reviewed{GW231213_111417}}
\expandafter\def\csname GW231220_173406_NAME\endcsname{\reviewed{GW231220_173406}}
\expandafter\def\csname GW231221_135041_NAME\endcsname{\reviewed{GW231221_135041}}
\expandafter\def\csname GW231223_032836_NAME\endcsname{\reviewed{GW231223_032836}}
\expandafter\def\csname GW231223_075055_NAME\endcsname{\reviewed{GW231223_075055}}
\expandafter\def\csname GW231223_202619_NAME\endcsname{\reviewed{GW231223_202619}}
\expandafter\def\csname GW231224_024321_NAME\endcsname{\reviewed{GW231224_024321}}
\expandafter\def\csname GW231226_101520_NAME\endcsname{\reviewed{GW231226_101520}}
\expandafter\def\csname GW231230_170116_NAME\endcsname{\reviewed{GW231230_170116}}
\expandafter\def\csname GW231231_120147_NAME\endcsname{\reviewed{GW231231_120147}}
\expandafter\def\csname GW231231_154016_NAME\endcsname{\reviewed{GW231231_154016}}
\expandafter\def\csname GW240104_164932_NAME\endcsname{\reviewed{GW240104_164932}}
\expandafter\def\csname GW240105_151143_NAME\endcsname{\reviewed{GW240105_151143}}
\expandafter\def\csname GW240107_013215_NAME\endcsname{\reviewed{GW240107_013215}}
\expandafter\def\csname GW240109_050431_NAME\endcsname{\reviewed{GW240109_050431}}

\expandafter\def\csname GW230517_044807_TIME\endcsname{\reviewed{04:48:07}}
\expandafter\def\csname GW230518_125908_TIME\endcsname{\reviewed{12:59:08}}
\expandafter\def\csname GW230528_145129_TIME\endcsname{\reviewed{14:51:29}}
\expandafter\def\csname GW230529_181500_TIME\endcsname{\reviewed{18:15:00}}
\expandafter\def\csname GW230531_141100_TIME\endcsname{\reviewed{14:11:00}}
\expandafter\def\csname GW230601_224134_TIME\endcsname{\reviewed{22:41:34}}
\expandafter\def\csname GW230603_174756_TIME\endcsname{\reviewed{17:47:56}}
\expandafter\def\csname GW230605_065343_TIME\endcsname{\reviewed{06:53:43}}
\expandafter\def\csname GW230606_004305_TIME\endcsname{\reviewed{00:43:05}}
\expandafter\def\csname GW230606_024545_TIME\endcsname{\reviewed{02:45:45}}
\expandafter\def\csname GW230606_065320_TIME\endcsname{\reviewed{06:53:20}}
\expandafter\def\csname GW230608_205047_TIME\endcsname{\reviewed{20:50:47}}
\expandafter\def\csname GW230609_010824_TIME\endcsname{\reviewed{01:08:24}}
\expandafter\def\csname GW230609_064958_TIME\endcsname{\reviewed{06:49:58}}
\expandafter\def\csname GW230610_061439_TIME\endcsname{\reviewed{06:14:39}}
\expandafter\def\csname GW230615_160825_TIME\endcsname{\reviewed{16:08:25}}
\expandafter\def\csname GW230618_102550_TIME\endcsname{\reviewed{10:25:49}}
\expandafter\def\csname GW230624_113103_TIME\endcsname{\reviewed{11:31:03}}
\expandafter\def\csname GW230624_214944_TIME\endcsname{\reviewed{21:49:44}}
\expandafter\def\csname GW230625_211655_TIME\endcsname{\reviewed{21:16:55}}
\expandafter\def\csname GW230627_015337_TIME\endcsname{\reviewed{01:53:37}}
\expandafter\def\csname GW230628_231200_TIME\endcsname{\reviewed{23:12:00}}
\expandafter\def\csname GW230630_070659_TIME\endcsname{\reviewed{07:06:59}}
\expandafter\def\csname GW230630_125806_TIME\endcsname{\reviewed{12:58:06}}
\expandafter\def\csname GW230630_234532_TIME\endcsname{\reviewed{23:45:32}}
\expandafter\def\csname GW230702_162025_TIME\endcsname{\reviewed{16:20:25}}
\expandafter\def\csname GW230702_185453_TIME\endcsname{\reviewed{18:54:53}}
\expandafter\def\csname GW230704_021211_TIME\endcsname{\reviewed{02:12:11}}
\expandafter\def\csname GW230704_212616_TIME\endcsname{\reviewed{21:26:16}}
\expandafter\def\csname GW230706_104333_TIME\endcsname{\reviewed{10:43:33}}
\expandafter\def\csname GW230707_124047_TIME\endcsname{\reviewed{12:40:47}}
\expandafter\def\csname GW230708_053705_TIME\endcsname{\reviewed{05:37:05}}
\expandafter\def\csname GW230708_071859_TIME\endcsname{\reviewed{07:18:59}}
\expandafter\def\csname GW230708_230935_TIME\endcsname{\reviewed{23:09:35}}
\expandafter\def\csname GW230709_063445_TIME\endcsname{\reviewed{06:34:45}}
\expandafter\def\csname GW230709_122727_TIME\endcsname{\reviewed{12:27:27}}
\expandafter\def\csname GW230712_090405_TIME\endcsname{\reviewed{09:04:05}}
\expandafter\def\csname GW230717_102139_TIME\endcsname{\reviewed{10:21:39}}
\expandafter\def\csname GW230721_222634_TIME\endcsname{\reviewed{22:26:34}}
\expandafter\def\csname GW230723_084820_TIME\endcsname{\reviewed{08:48:20}}
\expandafter\def\csname GW230723_101834_TIME\endcsname{\reviewed{10:18:34}}
\expandafter\def\csname GW230726_002940_TIME\endcsname{\reviewed{00:29:40}}
\expandafter\def\csname GW230728_083628_TIME\endcsname{\reviewed{08:36:28}}
\expandafter\def\csname GW230729_082317_TIME\endcsname{\reviewed{08:23:17}}
\expandafter\def\csname GW230731_215307_TIME\endcsname{\reviewed{21:53:07}}
\expandafter\def\csname GW230803_033412_TIME\endcsname{\reviewed{03:34:12}}
\expandafter\def\csname GW230805_034249_TIME\endcsname{\reviewed{03:42:49}}
\expandafter\def\csname GW230806_204041_TIME\endcsname{\reviewed{20:40:41}}
\expandafter\def\csname GW230807_205045_TIME\endcsname{\reviewed{20:50:45}}
\expandafter\def\csname GW230811_032116_TIME\endcsname{\reviewed{03:21:16}}
\expandafter\def\csname GW230814_061920_TIME\endcsname{\reviewed{06:19:20}}
\expandafter\def\csname GW230814_230901_TIME\endcsname{\reviewed{23:09:01}}
\expandafter\def\csname GW230817_212349_TIME\endcsname{\reviewed{21:23:49}}
\expandafter\def\csname GW230819_171910_TIME\endcsname{\reviewed{17:19:10}}
\expandafter\def\csname GW230820_212515_TIME\endcsname{\reviewed{21:25:15}}
\expandafter\def\csname GW230822_230337_TIME\endcsname{\reviewed{23:03:37}}
\expandafter\def\csname GW230823_142524_TIME\endcsname{\reviewed{14:25:24}}
\expandafter\def\csname GW230824_033047_TIME\endcsname{\reviewed{03:30:47}}
\expandafter\def\csname GW230824_135331_TIME\endcsname{\reviewed{13:53:31}}
\expandafter\def\csname GW230825_041334_TIME\endcsname{\reviewed{04:13:34}}
\expandafter\def\csname GW230830_064744_TIME\endcsname{\reviewed{06:47:44}}
\expandafter\def\csname GW230831_015414_TIME\endcsname{\reviewed{01:54:14}}
\expandafter\def\csname GW230831_134621_TIME\endcsname{\reviewed{13:46:21}}
\expandafter\def\csname GW230902_122814_TIME\endcsname{\reviewed{12:28:14}}
\expandafter\def\csname GW230902_150325_TIME\endcsname{\reviewed{15:03:25}}
\expandafter\def\csname GW230902_172430_TIME\endcsname{\reviewed{17:24:30}}
\expandafter\def\csname GW230902_224555_TIME\endcsname{\reviewed{22:45:55}}
\expandafter\def\csname GW230904_051013_TIME\endcsname{\reviewed{05:10:13}}
\expandafter\def\csname GW230904_152545_TIME\endcsname{\reviewed{15:25:45}}
\expandafter\def\csname GW230911_195324_TIME\endcsname{\reviewed{19:53:24}}
\expandafter\def\csname GW230914_111401_TIME\endcsname{\reviewed{11:14:01}}
\expandafter\def\csname GW230919_215712_TIME\endcsname{\reviewed{21:57:12}}
\expandafter\def\csname GW230920_064709_TIME\endcsname{\reviewed{06:47:09}}
\expandafter\def\csname GW230920_071124_TIME\endcsname{\reviewed{07:11:24}}
\expandafter\def\csname GW230922_020344_TIME\endcsname{\reviewed{02:03:44}}
\expandafter\def\csname GW230922_040658_TIME\endcsname{\reviewed{04:06:58}}
\expandafter\def\csname GW230924_124453_TIME\endcsname{\reviewed{12:44:53}}
\expandafter\def\csname GW230925_143957_TIME\endcsname{\reviewed{14:39:57}}
\expandafter\def\csname GW230927_043729_TIME\endcsname{\reviewed{04:37:29}}
\expandafter\def\csname GW230927_153832_TIME\endcsname{\reviewed{15:38:32}}
\expandafter\def\csname GW230928_215827_TIME\endcsname{\reviewed{21:58:27}}
\expandafter\def\csname GW230930_110730_TIME\endcsname{\reviewed{11:07:30}}
\expandafter\def\csname GW231001_140220_TIME\endcsname{\reviewed{14:02:20}}
\expandafter\def\csname GW231002_143916_TIME\endcsname{\reviewed{14:39:16}}
\expandafter\def\csname GW231004_232346_TIME\endcsname{\reviewed{23:23:46}}
\expandafter\def\csname GW231005_021030_TIME\endcsname{\reviewed{02:10:30}}
\expandafter\def\csname GW231005_091549_TIME\endcsname{\reviewed{09:15:49}}
\expandafter\def\csname GW231005_144455_TIME\endcsname{\reviewed{14:44:55}}
\expandafter\def\csname GW231007_134720_TIME\endcsname{\reviewed{13:47:20}}
\expandafter\def\csname GW231008_142521_TIME\endcsname{\reviewed{14:25:21}}
\expandafter\def\csname GW231013_135504_TIME\endcsname{\reviewed{13:55:04}}
\expandafter\def\csname GW231014_040532_TIME\endcsname{\reviewed{04:05:32}}
\expandafter\def\csname GW231018_233037_TIME\endcsname{\reviewed{23:30:37}}
\expandafter\def\csname GW231020_142947_TIME\endcsname{\reviewed{14:29:47}}
\expandafter\def\csname GW231024_023603_TIME\endcsname{\reviewed{02:36:03}}
\expandafter\def\csname GW231025_142306_TIME\endcsname{\reviewed{14:23:06}}
\expandafter\def\csname GW231026_130704_TIME\endcsname{\reviewed{13:07:04}}
\expandafter\def\csname GW231028_153006_TIME\endcsname{\reviewed{15:30:06}}
\expandafter\def\csname GW231029_111508_TIME\endcsname{\reviewed{11:15:08}}
\expandafter\def\csname GW231102_052214_TIME\endcsname{\reviewed{05:22:14}}
\expandafter\def\csname GW231102_071736_TIME\endcsname{\reviewed{07:17:36}}
\expandafter\def\csname GW231102_232433_TIME\endcsname{\reviewed{23:24:33}}
\expandafter\def\csname GW231104_133418_TIME\endcsname{\reviewed{13:34:18}}
\expandafter\def\csname GW231108_125142_TIME\endcsname{\reviewed{12:51:42}}
\expandafter\def\csname GW231110_040320_TIME\endcsname{\reviewed{04:03:20}}
\expandafter\def\csname GW231113_062050_TIME\endcsname{\reviewed{06:20:50}}
\expandafter\def\csname GW231113_112825_TIME\endcsname{\reviewed{11:28:25}}
\expandafter\def\csname GW231113_122623_TIME\endcsname{\reviewed{12:26:23}}
\expandafter\def\csname GW231113_150041_TIME\endcsname{\reviewed{15:00:41}}
\expandafter\def\csname GW231113_200417_TIME\endcsname{\reviewed{20:04:17}}
\expandafter\def\csname GW231114_043211_TIME\endcsname{\reviewed{04:32:11}}
\expandafter\def\csname GW231118_005626_TIME\endcsname{\reviewed{00:56:26}}
\expandafter\def\csname GW231118_071402_TIME\endcsname{\reviewed{07:14:02}}
\expandafter\def\csname GW231118_090602_TIME\endcsname{\reviewed{09:06:02}}
\expandafter\def\csname GW231119_075248_TIME\endcsname{\reviewed{07:52:48}}
\expandafter\def\csname GW231120_022103_TIME\endcsname{\reviewed{02:21:03}}
\expandafter\def\csname GW231123_135430_TIME\endcsname{\reviewed{13:54:30}}
\expandafter\def\csname GW231126_010928_TIME\endcsname{\reviewed{01:09:28}}
\expandafter\def\csname GW231127_061546_TIME\endcsname{\reviewed{06:15:46}}
\expandafter\def\csname GW231127_165300_TIME\endcsname{\reviewed{16:53:00}}
\expandafter\def\csname GW231129_081745_TIME\endcsname{\reviewed{08:17:45}}
\expandafter\def\csname GW231204_090648_TIME\endcsname{\reviewed{09:06:48}}
\expandafter\def\csname GW231206_010629_TIME\endcsname{\reviewed{01:06:29}}
\expandafter\def\csname GW231206_233134_TIME\endcsname{\reviewed{23:31:34}}
\expandafter\def\csname GW231206_233901_TIME\endcsname{\reviewed{23:39:01}}
\expandafter\def\csname GW231213_111417_TIME\endcsname{\reviewed{11:14:17}}
\expandafter\def\csname GW231220_173406_TIME\endcsname{\reviewed{17:34:06}}
\expandafter\def\csname GW231221_135041_TIME\endcsname{\reviewed{13:50:41}}
\expandafter\def\csname GW231223_032836_TIME\endcsname{\reviewed{03:28:36}}
\expandafter\def\csname GW231223_075055_TIME\endcsname{\reviewed{07:50:55}}
\expandafter\def\csname GW231223_202619_TIME\endcsname{\reviewed{20:26:19}}
\expandafter\def\csname GW231224_024321_TIME\endcsname{\reviewed{02:43:21}}
\expandafter\def\csname GW231226_101520_TIME\endcsname{\reviewed{10:15:20}}
\expandafter\def\csname GW231230_170116_TIME\endcsname{\reviewed{17:01:16}}
\expandafter\def\csname GW231231_120147_TIME\endcsname{\reviewed{12:01:47}}
\expandafter\def\csname GW231231_154016_TIME\endcsname{\reviewed{15:40:16}}
\expandafter\def\csname GW240104_164932_TIME\endcsname{\reviewed{16:49:32}}
\expandafter\def\csname GW240105_151143_TIME\endcsname{\reviewed{15:11:43}}
\expandafter\def\csname GW240107_013215_TIME\endcsname{\reviewed{01:32:15}}
\expandafter\def\csname GW240109_050431_TIME\endcsname{\reviewed{05:04:31}}

\expandafter\def\csname GW230517_044807_DATE\endcsname{\reviewed{2023-05-17}}
\expandafter\def\csname GW230518_125908_DATE\endcsname{\reviewed{2023-05-18}}
\expandafter\def\csname GW230528_145129_DATE\endcsname{\reviewed{2023-05-28}}
\expandafter\def\csname GW230529_181500_DATE\endcsname{\reviewed{2023-05-29}}
\expandafter\def\csname GW230531_141100_DATE\endcsname{\reviewed{2023-05-31}}
\expandafter\def\csname GW230601_224134_DATE\endcsname{\reviewed{2023-06-01}}
\expandafter\def\csname GW230603_174756_DATE\endcsname{\reviewed{2023-06-03}}
\expandafter\def\csname GW230605_065343_DATE\endcsname{\reviewed{2023-06-05}}
\expandafter\def\csname GW230606_004305_DATE\endcsname{\reviewed{2023-06-06}}
\expandafter\def\csname GW230606_024545_DATE\endcsname{\reviewed{2023-06-06}}
\expandafter\def\csname GW230606_065320_DATE\endcsname{\reviewed{2023-06-06}}
\expandafter\def\csname GW230608_205047_DATE\endcsname{\reviewed{2023-06-08}}
\expandafter\def\csname GW230609_010824_DATE\endcsname{\reviewed{2023-06-09}}
\expandafter\def\csname GW230609_064958_DATE\endcsname{\reviewed{2023-06-09}}
\expandafter\def\csname GW230610_061439_DATE\endcsname{\reviewed{2023-06-10}}
\expandafter\def\csname GW230615_160825_DATE\endcsname{\reviewed{2023-06-15}}
\expandafter\def\csname GW230618_102550_DATE\endcsname{\reviewed{2023-06-18}}
\expandafter\def\csname GW230624_113103_DATE\endcsname{\reviewed{2023-06-24}}
\expandafter\def\csname GW230624_214944_DATE\endcsname{\reviewed{2023-06-24}}
\expandafter\def\csname GW230625_211655_DATE\endcsname{\reviewed{2023-06-25}}
\expandafter\def\csname GW230627_015337_DATE\endcsname{\reviewed{2023-06-27}}
\expandafter\def\csname GW230628_231200_DATE\endcsname{\reviewed{2023-06-28}}
\expandafter\def\csname GW230630_070659_DATE\endcsname{\reviewed{2023-06-30}}
\expandafter\def\csname GW230630_125806_DATE\endcsname{\reviewed{2023-06-30}}
\expandafter\def\csname GW230630_234532_DATE\endcsname{\reviewed{2023-06-30}}
\expandafter\def\csname GW230702_162025_DATE\endcsname{\reviewed{2023-07-02}}
\expandafter\def\csname GW230702_185453_DATE\endcsname{\reviewed{2023-07-02}}
\expandafter\def\csname GW230704_021211_DATE\endcsname{\reviewed{2023-07-04}}
\expandafter\def\csname GW230704_212616_DATE\endcsname{\reviewed{2023-07-04}}
\expandafter\def\csname GW230706_104333_DATE\endcsname{\reviewed{2023-07-06}}
\expandafter\def\csname GW230707_124047_DATE\endcsname{\reviewed{2023-07-07}}
\expandafter\def\csname GW230708_053705_DATE\endcsname{\reviewed{2023-07-08}}
\expandafter\def\csname GW230708_071859_DATE\endcsname{\reviewed{2023-07-08}}
\expandafter\def\csname GW230708_230935_DATE\endcsname{\reviewed{2023-07-08}}
\expandafter\def\csname GW230709_063445_DATE\endcsname{\reviewed{2023-07-09}}
\expandafter\def\csname GW230709_122727_DATE\endcsname{\reviewed{2023-07-09}}
\expandafter\def\csname GW230712_090405_DATE\endcsname{\reviewed{2023-07-12}}
\expandafter\def\csname GW230717_102139_DATE\endcsname{\reviewed{2023-07-17}}
\expandafter\def\csname GW230721_222634_DATE\endcsname{\reviewed{2023-07-21}}
\expandafter\def\csname GW230723_084820_DATE\endcsname{\reviewed{2023-07-23}}
\expandafter\def\csname GW230723_101834_DATE\endcsname{\reviewed{2023-07-23}}
\expandafter\def\csname GW230726_002940_DATE\endcsname{\reviewed{2023-07-26}}
\expandafter\def\csname GW230728_083628_DATE\endcsname{\reviewed{2023-07-28}}
\expandafter\def\csname GW230729_082317_DATE\endcsname{\reviewed{2023-07-29}}
\expandafter\def\csname GW230731_215307_DATE\endcsname{\reviewed{2023-07-31}}
\expandafter\def\csname GW230803_033412_DATE\endcsname{\reviewed{2023-08-03}}
\expandafter\def\csname GW230805_034249_DATE\endcsname{\reviewed{2023-08-05}}
\expandafter\def\csname GW230806_204041_DATE\endcsname{\reviewed{2023-08-06}}
\expandafter\def\csname GW230807_205045_DATE\endcsname{\reviewed{2023-08-07}}
\expandafter\def\csname GW230811_032116_DATE\endcsname{\reviewed{2023-08-11}}
\expandafter\def\csname GW230814_061920_DATE\endcsname{\reviewed{2023-08-14}}
\expandafter\def\csname GW230814_230901_DATE\endcsname{\reviewed{2023-08-14}}
\expandafter\def\csname GW230817_212349_DATE\endcsname{\reviewed{2023-08-17}}
\expandafter\def\csname GW230819_171910_DATE\endcsname{\reviewed{2023-08-19}}
\expandafter\def\csname GW230820_212515_DATE\endcsname{\reviewed{2023-08-20}}
\expandafter\def\csname GW230822_230337_DATE\endcsname{\reviewed{2023-08-22}}
\expandafter\def\csname GW230823_142524_DATE\endcsname{\reviewed{2023-08-23}}
\expandafter\def\csname GW230824_033047_DATE\endcsname{\reviewed{2023-08-24}}
\expandafter\def\csname GW230824_135331_DATE\endcsname{\reviewed{2023-08-24}}
\expandafter\def\csname GW230825_041334_DATE\endcsname{\reviewed{2023-08-25}}
\expandafter\def\csname GW230830_064744_DATE\endcsname{\reviewed{2023-08-30}}
\expandafter\def\csname GW230831_015414_DATE\endcsname{\reviewed{2023-08-31}}
\expandafter\def\csname GW230831_134621_DATE\endcsname{\reviewed{2023-08-31}}
\expandafter\def\csname GW230902_122814_DATE\endcsname{\reviewed{2023-09-02}}
\expandafter\def\csname GW230902_150325_DATE\endcsname{\reviewed{2023-09-02}}
\expandafter\def\csname GW230902_172430_DATE\endcsname{\reviewed{2023-09-02}}
\expandafter\def\csname GW230902_224555_DATE\endcsname{\reviewed{2023-09-02}}
\expandafter\def\csname GW230904_051013_DATE\endcsname{\reviewed{2023-09-04}}
\expandafter\def\csname GW230904_152545_DATE\endcsname{\reviewed{2023-09-04}}
\expandafter\def\csname GW230911_195324_DATE\endcsname{\reviewed{2023-09-11}}
\expandafter\def\csname GW230914_111401_DATE\endcsname{\reviewed{2023-09-14}}
\expandafter\def\csname GW230919_215712_DATE\endcsname{\reviewed{2023-09-19}}
\expandafter\def\csname GW230920_064709_DATE\endcsname{\reviewed{2023-09-20}}
\expandafter\def\csname GW230920_071124_DATE\endcsname{\reviewed{2023-09-20}}
\expandafter\def\csname GW230922_020344_DATE\endcsname{\reviewed{2023-09-22}}
\expandafter\def\csname GW230922_040658_DATE\endcsname{\reviewed{2023-09-22}}
\expandafter\def\csname GW230924_124453_DATE\endcsname{\reviewed{2023-09-24}}
\expandafter\def\csname GW230925_143957_DATE\endcsname{\reviewed{2023-09-25}}
\expandafter\def\csname GW230927_043729_DATE\endcsname{\reviewed{2023-09-27}}
\expandafter\def\csname GW230927_153832_DATE\endcsname{\reviewed{2023-09-27}}
\expandafter\def\csname GW230928_215827_DATE\endcsname{\reviewed{2023-09-28}}
\expandafter\def\csname GW230930_110730_DATE\endcsname{\reviewed{2023-09-30}}
\expandafter\def\csname GW231001_140220_DATE\endcsname{\reviewed{2023-10-01}}
\expandafter\def\csname GW231002_143916_DATE\endcsname{\reviewed{2023-10-02}}
\expandafter\def\csname GW231004_232346_DATE\endcsname{\reviewed{2023-10-04}}
\expandafter\def\csname GW231005_021030_DATE\endcsname{\reviewed{2023-10-05}}
\expandafter\def\csname GW231005_091549_DATE\endcsname{\reviewed{2023-10-05}}
\expandafter\def\csname GW231005_144455_DATE\endcsname{\reviewed{2023-10-05}}
\expandafter\def\csname GW231007_134720_DATE\endcsname{\reviewed{2023-10-07}}
\expandafter\def\csname GW231008_142521_DATE\endcsname{\reviewed{2023-10-08}}
\expandafter\def\csname GW231013_135504_DATE\endcsname{\reviewed{2023-10-13}}
\expandafter\def\csname GW231014_040532_DATE\endcsname{\reviewed{2023-10-14}}
\expandafter\def\csname GW231018_233037_DATE\endcsname{\reviewed{2023-10-18}}
\expandafter\def\csname GW231020_142947_DATE\endcsname{\reviewed{2023-10-20}}
\expandafter\def\csname GW231024_023603_DATE\endcsname{\reviewed{2023-10-24}}
\expandafter\def\csname GW231025_142306_DATE\endcsname{\reviewed{2023-10-25}}
\expandafter\def\csname GW231026_130704_DATE\endcsname{\reviewed{2023-10-26}}
\expandafter\def\csname GW231028_153006_DATE\endcsname{\reviewed{2023-10-28}}
\expandafter\def\csname GW231029_111508_DATE\endcsname{\reviewed{2023-10-29}}
\expandafter\def\csname GW231102_052214_DATE\endcsname{\reviewed{2023-11-02}}
\expandafter\def\csname GW231102_071736_DATE\endcsname{\reviewed{2023-11-02}}
\expandafter\def\csname GW231102_232433_DATE\endcsname{\reviewed{2023-11-02}}
\expandafter\def\csname GW231104_133418_DATE\endcsname{\reviewed{2023-11-04}}
\expandafter\def\csname GW231108_125142_DATE\endcsname{\reviewed{2023-11-08}}
\expandafter\def\csname GW231110_040320_DATE\endcsname{\reviewed{2023-11-10}}
\expandafter\def\csname GW231113_062050_DATE\endcsname{\reviewed{2023-11-13}}
\expandafter\def\csname GW231113_112825_DATE\endcsname{\reviewed{2023-11-13}}
\expandafter\def\csname GW231113_122623_DATE\endcsname{\reviewed{2023-11-13}}
\expandafter\def\csname GW231113_150041_DATE\endcsname{\reviewed{2023-11-13}}
\expandafter\def\csname GW231113_200417_DATE\endcsname{\reviewed{2023-11-13}}
\expandafter\def\csname GW231114_043211_DATE\endcsname{\reviewed{2023-11-14}}
\expandafter\def\csname GW231118_005626_DATE\endcsname{\reviewed{2023-11-18}}
\expandafter\def\csname GW231118_071402_DATE\endcsname{\reviewed{2023-11-18}}
\expandafter\def\csname GW231118_090602_DATE\endcsname{\reviewed{2023-11-18}}
\expandafter\def\csname GW231119_075248_DATE\endcsname{\reviewed{2023-11-19}}
\expandafter\def\csname GW231120_022103_DATE\endcsname{\reviewed{2023-11-20}}
\expandafter\def\csname GW231123_135430_DATE\endcsname{\reviewed{2023-11-23}}
\expandafter\def\csname GW231126_010928_DATE\endcsname{\reviewed{2023-11-26}}
\expandafter\def\csname GW231127_061546_DATE\endcsname{\reviewed{2023-11-27}}
\expandafter\def\csname GW231127_165300_DATE\endcsname{\reviewed{2023-11-27}}
\expandafter\def\csname GW231129_081745_DATE\endcsname{\reviewed{2023-11-29}}
\expandafter\def\csname GW231204_090648_DATE\endcsname{\reviewed{2023-12-04}}
\expandafter\def\csname GW231206_010629_DATE\endcsname{\reviewed{2023-12-06}}
\expandafter\def\csname GW231206_233134_DATE\endcsname{\reviewed{2023-12-06}}
\expandafter\def\csname GW231206_233901_DATE\endcsname{\reviewed{2023-12-06}}
\expandafter\def\csname GW231213_111417_DATE\endcsname{\reviewed{2023-12-13}}
\expandafter\def\csname GW231220_173406_DATE\endcsname{\reviewed{2023-12-20}}
\expandafter\def\csname GW231221_135041_DATE\endcsname{\reviewed{2023-12-21}}
\expandafter\def\csname GW231223_032836_DATE\endcsname{\reviewed{2023-12-23}}
\expandafter\def\csname GW231223_075055_DATE\endcsname{\reviewed{2023-12-23}}
\expandafter\def\csname GW231223_202619_DATE\endcsname{\reviewed{2023-12-23}}
\expandafter\def\csname GW231224_024321_DATE\endcsname{\reviewed{2023-12-24}}
\expandafter\def\csname GW231226_101520_DATE\endcsname{\reviewed{2023-12-26}}
\expandafter\def\csname GW231230_170116_DATE\endcsname{\reviewed{2023-12-30}}
\expandafter\def\csname GW231231_120147_DATE\endcsname{\reviewed{2023-12-31}}
\expandafter\def\csname GW231231_154016_DATE\endcsname{\reviewed{2023-12-31}}
\expandafter\def\csname GW240104_164932_DATE\endcsname{\reviewed{2024-01-04}}
\expandafter\def\csname GW240105_151143_DATE\endcsname{\reviewed{2024-01-05}}
\expandafter\def\csname GW240107_013215_DATE\endcsname{\reviewed{2024-01-07}}
\expandafter\def\csname GW240109_050431_DATE\endcsname{\reviewed{2024-01-09}}

\expandafter\def\csname GW230517_044807_PUBLIC\endcsname{\reviewed{False}}
\expandafter\def\csname GW230518_125908_PUBLIC\endcsname{\reviewed{True}}
\expandafter\def\csname GW230528_145129_PUBLIC\endcsname{\reviewed{True}}
\expandafter\def\csname GW230529_181500_PUBLIC\endcsname{\reviewed{True}}
\expandafter\def\csname GW230531_141100_PUBLIC\endcsname{\reviewed{False}}
\expandafter\def\csname GW230601_224134_PUBLIC\endcsname{\reviewed{True}}
\expandafter\def\csname GW230603_174756_PUBLIC\endcsname{\reviewed{False}}
\expandafter\def\csname GW230605_065343_PUBLIC\endcsname{\reviewed{True}}
\expandafter\def\csname GW230606_004305_PUBLIC\endcsname{\reviewed{True}}
\expandafter\def\csname GW230606_024545_PUBLIC\endcsname{\reviewed{False}}
\expandafter\def\csname GW230606_065320_PUBLIC\endcsname{\reviewed{True}}
\expandafter\def\csname GW230608_205047_PUBLIC\endcsname{\reviewed{True}}
\expandafter\def\csname GW230609_010824_PUBLIC\endcsname{\reviewed{True}}
\expandafter\def\csname GW230609_064958_PUBLIC\endcsname{\reviewed{True}}
\expandafter\def\csname GW230610_061439_PUBLIC\endcsname{\reviewed{False}}
\expandafter\def\csname GW230615_160825_PUBLIC\endcsname{\reviewed{True}}
\expandafter\def\csname GW230618_102550_PUBLIC\endcsname{\reviewed{True}}
\expandafter\def\csname GW230624_113103_PUBLIC\endcsname{\reviewed{True}}
\expandafter\def\csname GW230624_214944_PUBLIC\endcsname{\reviewed{True}}
\expandafter\def\csname GW230625_211655_PUBLIC\endcsname{\reviewed{True}}
\expandafter\def\csname GW230627_015337_PUBLIC\endcsname{\reviewed{True}}
\expandafter\def\csname GW230628_231200_PUBLIC\endcsname{\reviewed{True}}
\expandafter\def\csname GW230630_070659_PUBLIC\endcsname{\reviewed{False}}
\expandafter\def\csname GW230630_125806_PUBLIC\endcsname{\reviewed{True}}
\expandafter\def\csname GW230630_234532_PUBLIC\endcsname{\reviewed{True}}
\expandafter\def\csname GW230702_162025_PUBLIC\endcsname{\reviewed{False}}
\expandafter\def\csname GW230702_185453_PUBLIC\endcsname{\reviewed{True}}
\expandafter\def\csname GW230704_021211_PUBLIC\endcsname{\reviewed{True}}
\expandafter\def\csname GW230704_212616_PUBLIC\endcsname{\reviewed{True}}
\expandafter\def\csname GW230706_104333_PUBLIC\endcsname{\reviewed{True}}
\expandafter\def\csname GW230707_124047_PUBLIC\endcsname{\reviewed{True}}
\expandafter\def\csname GW230708_053705_PUBLIC\endcsname{\reviewed{True}}
\expandafter\def\csname GW230708_071859_PUBLIC\endcsname{\reviewed{True}}
\expandafter\def\csname GW230708_230935_PUBLIC\endcsname{\reviewed{True}}
\expandafter\def\csname GW230709_063445_PUBLIC\endcsname{\reviewed{True}}
\expandafter\def\csname GW230709_122727_PUBLIC\endcsname{\reviewed{True}}
\expandafter\def\csname GW230712_090405_PUBLIC\endcsname{\reviewed{True}}
\expandafter\def\csname GW230717_102139_PUBLIC\endcsname{\reviewed{True}}
\expandafter\def\csname GW230721_222634_PUBLIC\endcsname{\reviewed{True}}
\expandafter\def\csname GW230723_084820_PUBLIC\endcsname{\reviewed{True}}
\expandafter\def\csname GW230723_101834_PUBLIC\endcsname{\reviewed{True}}
\expandafter\def\csname GW230726_002940_PUBLIC\endcsname{\reviewed{True}}
\expandafter\def\csname GW230728_083628_PUBLIC\endcsname{\reviewed{True}}
\expandafter\def\csname GW230729_082317_PUBLIC\endcsname{\reviewed{True}}
\expandafter\def\csname GW230731_215307_PUBLIC\endcsname{\reviewed{True}}
\expandafter\def\csname GW230803_033412_PUBLIC\endcsname{\reviewed{True}}
\expandafter\def\csname GW230805_034249_PUBLIC\endcsname{\reviewed{True}}
\expandafter\def\csname GW230806_204041_PUBLIC\endcsname{\reviewed{True}}
\expandafter\def\csname GW230807_205045_PUBLIC\endcsname{\reviewed{True}}
\expandafter\def\csname GW230811_032116_PUBLIC\endcsname{\reviewed{True}}
\expandafter\def\csname GW230814_061920_PUBLIC\endcsname{\reviewed{True}}
\expandafter\def\csname GW230814_230901_PUBLIC\endcsname{\reviewed{True}}
\expandafter\def\csname GW230817_212349_PUBLIC\endcsname{\reviewed{True}}
\expandafter\def\csname GW230819_171910_PUBLIC\endcsname{\reviewed{True}}
\expandafter\def\csname GW230820_212515_PUBLIC\endcsname{\reviewed{True}}
\expandafter\def\csname GW230822_230337_PUBLIC\endcsname{\reviewed{True}}
\expandafter\def\csname GW230823_142524_PUBLIC\endcsname{\reviewed{True}}
\expandafter\def\csname GW230824_033047_PUBLIC\endcsname{\reviewed{True}}
\expandafter\def\csname GW230824_135331_PUBLIC\endcsname{\reviewed{True}}
\expandafter\def\csname GW230825_041334_PUBLIC\endcsname{\reviewed{True}}
\expandafter\def\csname GW230830_064744_PUBLIC\endcsname{\reviewed{True}}
\expandafter\def\csname GW230831_015414_PUBLIC\endcsname{\reviewed{True}}
\expandafter\def\csname GW230831_134621_PUBLIC\endcsname{\reviewed{True}}
\expandafter\def\csname GW230902_122814_PUBLIC\endcsname{\reviewed{False}}
\expandafter\def\csname GW230902_150325_PUBLIC\endcsname{\reviewed{True}}
\expandafter\def\csname GW230902_172430_PUBLIC\endcsname{\reviewed{True}}
\expandafter\def\csname GW230902_224555_PUBLIC\endcsname{\reviewed{True}}
\expandafter\def\csname GW230904_051013_PUBLIC\endcsname{\reviewed{True}}
\expandafter\def\csname GW230904_152545_PUBLIC\endcsname{\reviewed{True}}
\expandafter\def\csname GW230911_195324_PUBLIC\endcsname{\reviewed{True}}
\expandafter\def\csname GW230914_111401_PUBLIC\endcsname{\reviewed{True}}
\expandafter\def\csname GW230919_215712_PUBLIC\endcsname{\reviewed{True}}
\expandafter\def\csname GW230920_064709_PUBLIC\endcsname{\reviewed{True}}
\expandafter\def\csname GW230920_071124_PUBLIC\endcsname{\reviewed{True}}
\expandafter\def\csname GW230922_020344_PUBLIC\endcsname{\reviewed{True}}
\expandafter\def\csname GW230922_040658_PUBLIC\endcsname{\reviewed{True}}
\expandafter\def\csname GW230924_124453_PUBLIC\endcsname{\reviewed{True}}
\expandafter\def\csname GW230925_143957_PUBLIC\endcsname{\reviewed{True}}
\expandafter\def\csname GW230927_043729_PUBLIC\endcsname{\reviewed{True}}
\expandafter\def\csname GW230927_153832_PUBLIC\endcsname{\reviewed{True}}
\expandafter\def\csname GW230928_215827_PUBLIC\endcsname{\reviewed{True}}
\expandafter\def\csname GW230930_110730_PUBLIC\endcsname{\reviewed{True}}
\expandafter\def\csname GW231001_140220_PUBLIC\endcsname{\reviewed{True}}
\expandafter\def\csname GW231002_143916_PUBLIC\endcsname{\reviewed{True}}
\expandafter\def\csname GW231004_232346_PUBLIC\endcsname{\reviewed{True}}
\expandafter\def\csname GW231005_021030_PUBLIC\endcsname{\reviewed{True}}
\expandafter\def\csname GW231005_091549_PUBLIC\endcsname{\reviewed{True}}
\expandafter\def\csname GW231005_144455_PUBLIC\endcsname{\reviewed{False}}
\expandafter\def\csname GW231007_134720_PUBLIC\endcsname{\reviewed{True}}
\expandafter\def\csname GW231008_142521_PUBLIC\endcsname{\reviewed{True}}
\expandafter\def\csname GW231013_135504_PUBLIC\endcsname{\reviewed{True}}
\expandafter\def\csname GW231014_040532_PUBLIC\endcsname{\reviewed{True}}
\expandafter\def\csname GW231018_233037_PUBLIC\endcsname{\reviewed{True}}
\expandafter\def\csname GW231020_142947_PUBLIC\endcsname{\reviewed{True}}
\expandafter\def\csname GW231024_023603_PUBLIC\endcsname{\reviewed{True}}
\expandafter\def\csname GW231025_142306_PUBLIC\endcsname{\reviewed{True}}
\expandafter\def\csname GW231026_130704_PUBLIC\endcsname{\reviewed{True}}
\expandafter\def\csname GW231028_153006_PUBLIC\endcsname{\reviewed{True}}
\expandafter\def\csname GW231029_111508_PUBLIC\endcsname{\reviewed{True}}
\expandafter\def\csname GW231102_052214_PUBLIC\endcsname{\reviewed{True}}
\expandafter\def\csname GW231102_071736_PUBLIC\endcsname{\reviewed{True}}
\expandafter\def\csname GW231102_232433_PUBLIC\endcsname{\reviewed{True}}
\expandafter\def\csname GW231104_133418_PUBLIC\endcsname{\reviewed{True}}
\expandafter\def\csname GW231108_125142_PUBLIC\endcsname{\reviewed{True}}
\expandafter\def\csname GW231110_040320_PUBLIC\endcsname{\reviewed{True}}
\expandafter\def\csname GW231113_062050_PUBLIC\endcsname{\reviewed{True}}
\expandafter\def\csname GW231113_112825_PUBLIC\endcsname{\reviewed{True}}
\expandafter\def\csname GW231113_122623_PUBLIC\endcsname{\reviewed{True}}
\expandafter\def\csname GW231113_150041_PUBLIC\endcsname{\reviewed{True}}
\expandafter\def\csname GW231113_200417_PUBLIC\endcsname{\reviewed{True}}
\expandafter\def\csname GW231114_043211_PUBLIC\endcsname{\reviewed{True}}
\expandafter\def\csname GW231118_005626_PUBLIC\endcsname{\reviewed{True}}
\expandafter\def\csname GW231118_071402_PUBLIC\endcsname{\reviewed{True}}
\expandafter\def\csname GW231118_090602_PUBLIC\endcsname{\reviewed{True}}
\expandafter\def\csname GW231119_075248_PUBLIC\endcsname{\reviewed{True}}
\expandafter\def\csname GW231120_022103_PUBLIC\endcsname{\reviewed{True}}
\expandafter\def\csname GW231123_135430_PUBLIC\endcsname{\reviewed{True}}
\expandafter\def\csname GW231126_010928_PUBLIC\endcsname{\reviewed{True}}
\expandafter\def\csname GW231127_061546_PUBLIC\endcsname{\reviewed{True}}
\expandafter\def\csname GW231127_165300_PUBLIC\endcsname{\reviewed{True}}
\expandafter\def\csname GW231129_081745_PUBLIC\endcsname{\reviewed{True}}
\expandafter\def\csname GW231204_090648_PUBLIC\endcsname{\reviewed{True}}
\expandafter\def\csname GW231206_010629_PUBLIC\endcsname{\reviewed{True}}
\expandafter\def\csname GW231206_233134_PUBLIC\endcsname{\reviewed{True}}
\expandafter\def\csname GW231206_233901_PUBLIC\endcsname{\reviewed{True}}
\expandafter\def\csname GW231213_111417_PUBLIC\endcsname{\reviewed{True}}
\expandafter\def\csname GW231220_173406_PUBLIC\endcsname{\reviewed{True}}
\expandafter\def\csname GW231221_135041_PUBLIC\endcsname{\reviewed{True}}
\expandafter\def\csname GW231223_032836_PUBLIC\endcsname{\reviewed{True}}
\expandafter\def\csname GW231223_075055_PUBLIC\endcsname{\reviewed{True}}
\expandafter\def\csname GW231223_202619_PUBLIC\endcsname{\reviewed{True}}
\expandafter\def\csname GW231224_024321_PUBLIC\endcsname{\reviewed{True}}
\expandafter\def\csname GW231226_101520_PUBLIC\endcsname{\reviewed{True}}
\expandafter\def\csname GW231230_170116_PUBLIC\endcsname{\reviewed{True}}
\expandafter\def\csname GW231231_120147_PUBLIC\endcsname{\reviewed{True}}
\expandafter\def\csname GW231231_154016_PUBLIC\endcsname{\reviewed{True}}
\expandafter\def\csname GW240104_164932_PUBLIC\endcsname{\reviewed{True}}
\expandafter\def\csname GW240105_151143_PUBLIC\endcsname{\reviewed{False}}
\expandafter\def\csname GW240107_013215_PUBLIC\endcsname{\reviewed{True}}
\expandafter\def\csname GW240109_050431_PUBLIC\endcsname{\reviewed{True}}

\expandafter\def\csname GW230517_044807_INSTRUMENTS\endcsname{\reviewed{HL}}
\expandafter\def\csname GW230518_125908_INSTRUMENTS\endcsname{\reviewed{HL}}
\expandafter\def\csname GW230528_145129_INSTRUMENTS\endcsname{\reviewed{HL}}
\expandafter\def\csname GW230529_181500_INSTRUMENTS\endcsname{\reviewed{L}}
\expandafter\def\csname GW230531_141100_INSTRUMENTS\endcsname{\reviewed{L}}
\expandafter\def\csname GW230601_224134_INSTRUMENTS\endcsname{\reviewed{HL}}
\expandafter\def\csname GW230603_174756_INSTRUMENTS\endcsname{\reviewed{HL}}
\expandafter\def\csname GW230605_065343_INSTRUMENTS\endcsname{\reviewed{HL}}
\expandafter\def\csname GW230606_004305_INSTRUMENTS\endcsname{\reviewed{HL}}
\expandafter\def\csname GW230606_024545_INSTRUMENTS\endcsname{\reviewed{HL}}
\expandafter\def\csname GW230606_065320_INSTRUMENTS\endcsname{\reviewed{HL}}
\expandafter\def\csname GW230608_205047_INSTRUMENTS\endcsname{\reviewed{HL}}
\expandafter\def\csname GW230609_010824_INSTRUMENTS\endcsname{\reviewed{HL}}
\expandafter\def\csname GW230609_064958_INSTRUMENTS\endcsname{\reviewed{HL}}
\expandafter\def\csname GW230610_061439_INSTRUMENTS\endcsname{\reviewed{HL}}
\expandafter\def\csname GW230615_160825_INSTRUMENTS\endcsname{\reviewed{HL}}
\expandafter\def\csname GW230618_102550_INSTRUMENTS\endcsname{\reviewed{HL}}
\expandafter\def\csname GW230624_113103_INSTRUMENTS\endcsname{\reviewed{HL}}
\expandafter\def\csname GW230624_214944_INSTRUMENTS\endcsname{\reviewed{H}}
\expandafter\def\csname GW230625_211655_INSTRUMENTS\endcsname{\reviewed{HL}}
\expandafter\def\csname GW230627_015337_INSTRUMENTS\endcsname{\reviewed{HL}}
\expandafter\def\csname GW230628_231200_INSTRUMENTS\endcsname{\reviewed{HL}}
\expandafter\def\csname GW230630_070659_INSTRUMENTS\endcsname{\reviewed{HL}}
\expandafter\def\csname GW230630_125806_INSTRUMENTS\endcsname{\reviewed{HL}}
\expandafter\def\csname GW230630_234532_INSTRUMENTS\endcsname{\reviewed{HL}}
\expandafter\def\csname GW230702_162025_INSTRUMENTS\endcsname{\reviewed{HL}}
\expandafter\def\csname GW230702_185453_INSTRUMENTS\endcsname{\reviewed{HL}}
\expandafter\def\csname GW230704_021211_INSTRUMENTS\endcsname{\reviewed{HL}}
\expandafter\def\csname GW230704_212616_INSTRUMENTS\endcsname{\reviewed{HL}}
\expandafter\def\csname GW230706_104333_INSTRUMENTS\endcsname{\reviewed{HL}}
\expandafter\def\csname GW230707_124047_INSTRUMENTS\endcsname{\reviewed{HL}}
\expandafter\def\csname GW230708_053705_INSTRUMENTS\endcsname{\reviewed{HL}}
\expandafter\def\csname GW230708_071859_INSTRUMENTS\endcsname{\reviewed{HL}}
\expandafter\def\csname GW230708_230935_INSTRUMENTS\endcsname{\reviewed{HL}}
\expandafter\def\csname GW230709_063445_INSTRUMENTS\endcsname{\reviewed{HL}}
\expandafter\def\csname GW230709_122727_INSTRUMENTS\endcsname{\reviewed{HL}}
\expandafter\def\csname GW230712_090405_INSTRUMENTS\endcsname{\reviewed{HL}}
\expandafter\def\csname GW230717_102139_INSTRUMENTS\endcsname{\reviewed{HL}}
\expandafter\def\csname GW230721_222634_INSTRUMENTS\endcsname{\reviewed{HL}}
\expandafter\def\csname GW230723_084820_INSTRUMENTS\endcsname{\reviewed{HL}}
\expandafter\def\csname GW230723_101834_INSTRUMENTS\endcsname{\reviewed{HL}}
\expandafter\def\csname GW230726_002940_INSTRUMENTS\endcsname{\reviewed{L}}
\expandafter\def\csname GW230728_083628_INSTRUMENTS\endcsname{\reviewed{HL}}
\expandafter\def\csname GW230729_082317_INSTRUMENTS\endcsname{\reviewed{HL}}
\expandafter\def\csname GW230731_215307_INSTRUMENTS\endcsname{\reviewed{HL}}
\expandafter\def\csname GW230803_033412_INSTRUMENTS\endcsname{\reviewed{HL}}
\expandafter\def\csname GW230805_034249_INSTRUMENTS\endcsname{\reviewed{HL}}
\expandafter\def\csname GW230806_204041_INSTRUMENTS\endcsname{\reviewed{HL}}
\expandafter\def\csname GW230807_205045_INSTRUMENTS\endcsname{\reviewed{HL}}
\expandafter\def\csname GW230811_032116_INSTRUMENTS\endcsname{\reviewed{HL}}
\expandafter\def\csname GW230814_061920_INSTRUMENTS\endcsname{\reviewed{HL}}
\expandafter\def\csname GW230814_230901_INSTRUMENTS\endcsname{\reviewed{L}}
\expandafter\def\csname GW230817_212349_INSTRUMENTS\endcsname{\reviewed{HL}}
\expandafter\def\csname GW230819_171910_INSTRUMENTS\endcsname{\reviewed{HL}}
\expandafter\def\csname GW230820_212515_INSTRUMENTS\endcsname{\reviewed{HL}}
\expandafter\def\csname GW230822_230337_INSTRUMENTS\endcsname{\reviewed{HL}}
\expandafter\def\csname GW230823_142524_INSTRUMENTS\endcsname{\reviewed{HL}}
\expandafter\def\csname GW230824_033047_INSTRUMENTS\endcsname{\reviewed{HL}}
\expandafter\def\csname GW230824_135331_INSTRUMENTS\endcsname{\reviewed{HL}}
\expandafter\def\csname GW230825_041334_INSTRUMENTS\endcsname{\reviewed{HL}}
\expandafter\def\csname GW230830_064744_INSTRUMENTS\endcsname{\reviewed{HL}}
\expandafter\def\csname GW230831_015414_INSTRUMENTS\endcsname{\reviewed{HL}}
\expandafter\def\csname GW230831_134621_INSTRUMENTS\endcsname{\reviewed{HL}}
\expandafter\def\csname GW230902_122814_INSTRUMENTS\endcsname{\reviewed{HL}}
\expandafter\def\csname GW230902_150325_INSTRUMENTS\endcsname{\reviewed{HL}}
\expandafter\def\csname GW230902_172430_INSTRUMENTS\endcsname{\reviewed{HL}}
\expandafter\def\csname GW230902_224555_INSTRUMENTS\endcsname{\reviewed{HL}}
\expandafter\def\csname GW230904_051013_INSTRUMENTS\endcsname{\reviewed{HL}}
\expandafter\def\csname GW230904_152545_INSTRUMENTS\endcsname{\reviewed{HL}}
\expandafter\def\csname GW230911_195324_INSTRUMENTS\endcsname{\reviewed{H}}
\expandafter\def\csname GW230914_111401_INSTRUMENTS\endcsname{\reviewed{HL}}
\expandafter\def\csname GW230919_215712_INSTRUMENTS\endcsname{\reviewed{HL}}
\expandafter\def\csname GW230920_064709_INSTRUMENTS\endcsname{\reviewed{HL}}
\expandafter\def\csname GW230920_071124_INSTRUMENTS\endcsname{\reviewed{HL}}
\expandafter\def\csname GW230922_020344_INSTRUMENTS\endcsname{\reviewed{HL}}
\expandafter\def\csname GW230922_040658_INSTRUMENTS\endcsname{\reviewed{HL}}
\expandafter\def\csname GW230924_124453_INSTRUMENTS\endcsname{\reviewed{HL}}
\expandafter\def\csname GW230925_143957_INSTRUMENTS\endcsname{\reviewed{HL}}
\expandafter\def\csname GW230927_043729_INSTRUMENTS\endcsname{\reviewed{HL}}
\expandafter\def\csname GW230927_153832_INSTRUMENTS\endcsname{\reviewed{HL}}
\expandafter\def\csname GW230928_215827_INSTRUMENTS\endcsname{\reviewed{HL}}
\expandafter\def\csname GW230930_110730_INSTRUMENTS\endcsname{\reviewed{HL}}
\expandafter\def\csname GW231001_140220_INSTRUMENTS\endcsname{\reviewed{HL}}
\expandafter\def\csname GW231002_143916_INSTRUMENTS\endcsname{\reviewed{HL}}
\expandafter\def\csname GW231004_232346_INSTRUMENTS\endcsname{\reviewed{HL}}
\expandafter\def\csname GW231005_021030_INSTRUMENTS\endcsname{\reviewed{HL}}
\expandafter\def\csname GW231005_091549_INSTRUMENTS\endcsname{\reviewed{HL}}
\expandafter\def\csname GW231005_144455_INSTRUMENTS\endcsname{\reviewed{HL}}
\expandafter\def\csname GW231007_134720_INSTRUMENTS\endcsname{\reviewed{HL}}
\expandafter\def\csname GW231008_142521_INSTRUMENTS\endcsname{\reviewed{HL}}
\expandafter\def\csname GW231013_135504_INSTRUMENTS\endcsname{\reviewed{HL}}
\expandafter\def\csname GW231014_040532_INSTRUMENTS\endcsname{\reviewed{HL}}
\expandafter\def\csname GW231018_233037_INSTRUMENTS\endcsname{\reviewed{HL}}
\expandafter\def\csname GW231020_142947_INSTRUMENTS\endcsname{\reviewed{HL}}
\expandafter\def\csname GW231024_023603_INSTRUMENTS\endcsname{\reviewed{HL}}
\expandafter\def\csname GW231025_142306_INSTRUMENTS\endcsname{\reviewed{HL}}
\expandafter\def\csname GW231026_130704_INSTRUMENTS\endcsname{\reviewed{HL}}
\expandafter\def\csname GW231028_153006_INSTRUMENTS\endcsname{\reviewed{HL}}
\expandafter\def\csname GW231029_111508_INSTRUMENTS\endcsname{\reviewed{L}}
\expandafter\def\csname GW231102_052214_INSTRUMENTS\endcsname{\reviewed{HL}}
\expandafter\def\csname GW231102_071736_INSTRUMENTS\endcsname{\reviewed{HL}}
\expandafter\def\csname GW231102_232433_INSTRUMENTS\endcsname{\reviewed{HL}}
\expandafter\def\csname GW231104_133418_INSTRUMENTS\endcsname{\reviewed{HL}}
\expandafter\def\csname GW231108_125142_INSTRUMENTS\endcsname{\reviewed{HL}}
\expandafter\def\csname GW231110_040320_INSTRUMENTS\endcsname{\reviewed{HL}}
\expandafter\def\csname GW231113_062050_INSTRUMENTS\endcsname{\reviewed{HL}}
\expandafter\def\csname GW231113_112825_INSTRUMENTS\endcsname{\reviewed{HL}}
\expandafter\def\csname GW231113_122623_INSTRUMENTS\endcsname{\reviewed{HL}}
\expandafter\def\csname GW231113_150041_INSTRUMENTS\endcsname{\reviewed{HL}}
\expandafter\def\csname GW231113_200417_INSTRUMENTS\endcsname{\reviewed{HL}}
\expandafter\def\csname GW231114_043211_INSTRUMENTS\endcsname{\reviewed{HL}}
\expandafter\def\csname GW231118_005626_INSTRUMENTS\endcsname{\reviewed{HL}}
\expandafter\def\csname GW231118_071402_INSTRUMENTS\endcsname{\reviewed{HL}}
\expandafter\def\csname GW231118_090602_INSTRUMENTS\endcsname{\reviewed{HL}}
\expandafter\def\csname GW231119_075248_INSTRUMENTS\endcsname{\reviewed{HL}}
\expandafter\def\csname GW231120_022103_INSTRUMENTS\endcsname{\reviewed{HL}}
\expandafter\def\csname GW231123_135430_INSTRUMENTS\endcsname{\reviewed{HL}}
\expandafter\def\csname GW231126_010928_INSTRUMENTS\endcsname{\reviewed{HL}}
\expandafter\def\csname GW231127_061546_INSTRUMENTS\endcsname{\reviewed{HL}}
\expandafter\def\csname GW231127_165300_INSTRUMENTS\endcsname{\reviewed{HL}}
\expandafter\def\csname GW231129_081745_INSTRUMENTS\endcsname{\reviewed{HL}}
\expandafter\def\csname GW231204_090648_INSTRUMENTS\endcsname{\reviewed{HL}}
\expandafter\def\csname GW231206_010629_INSTRUMENTS\endcsname{\reviewed{HL}}
\expandafter\def\csname GW231206_233134_INSTRUMENTS\endcsname{\reviewed{HL}}
\expandafter\def\csname GW231206_233901_INSTRUMENTS\endcsname{\reviewed{HL}}
\expandafter\def\csname GW231213_111417_INSTRUMENTS\endcsname{\reviewed{HL}}
\expandafter\def\csname GW231220_173406_INSTRUMENTS\endcsname{\reviewed{HL}}
\expandafter\def\csname GW231221_135041_INSTRUMENTS\endcsname{\reviewed{HL}}
\expandafter\def\csname GW231223_032836_INSTRUMENTS\endcsname{\reviewed{HL}}
\expandafter\def\csname GW231223_075055_INSTRUMENTS\endcsname{\reviewed{HL}}
\expandafter\def\csname GW231223_202619_INSTRUMENTS\endcsname{\reviewed{H}}
\expandafter\def\csname GW231224_024321_INSTRUMENTS\endcsname{\reviewed{HL}}
\expandafter\def\csname GW231226_101520_INSTRUMENTS\endcsname{\reviewed{HL}}
\expandafter\def\csname GW231230_170116_INSTRUMENTS\endcsname{\reviewed{HL}}
\expandafter\def\csname GW231231_120147_INSTRUMENTS\endcsname{\reviewed{HL}}
\expandafter\def\csname GW231231_154016_INSTRUMENTS\endcsname{\reviewed{H}}
\expandafter\def\csname GW240104_164932_INSTRUMENTS\endcsname{\reviewed{H}}
\expandafter\def\csname GW240105_151143_INSTRUMENTS\endcsname{\reviewed{H}}
\expandafter\def\csname GW240107_013215_INSTRUMENTS\endcsname{\reviewed{HL}}
\expandafter\def\csname GW240109_050431_INSTRUMENTS\endcsname{\reviewed{H}}

\expandafter\def\csname GW230517_044807_PARTINSTRUMENTS\endcsname{\reviewed{HL}}
\expandafter\def\csname GW230518_125908_PARTINSTRUMENTS\endcsname{\reviewed{HL}}
\expandafter\def\csname GW230528_145129_PARTINSTRUMENTS\endcsname{\reviewed{HL}}
\expandafter\def\csname GW230529_181500_PARTINSTRUMENTS\endcsname{\reviewed{L}}
\expandafter\def\csname GW230531_141100_PARTINSTRUMENTS\endcsname{\reviewed{L}}
\expandafter\def\csname GW230601_224134_PARTINSTRUMENTS\endcsname{\reviewed{HL}}
\expandafter\def\csname GW230603_174756_PARTINSTRUMENTS\endcsname{\reviewed{HL}}
\expandafter\def\csname GW230605_065343_PARTINSTRUMENTS\endcsname{\reviewed{HL}}
\expandafter\def\csname GW230606_004305_PARTINSTRUMENTS\endcsname{\reviewed{HL}}
\expandafter\def\csname GW230606_024545_PARTINSTRUMENTS\endcsname{\reviewed{HL}}
\expandafter\def\csname GW230606_065320_PARTINSTRUMENTS\endcsname{\reviewed{HL}}
\expandafter\def\csname GW230608_205047_PARTINSTRUMENTS\endcsname{\reviewed{HL}}
\expandafter\def\csname GW230609_010824_PARTINSTRUMENTS\endcsname{\reviewed{HL}}
\expandafter\def\csname GW230609_064958_PARTINSTRUMENTS\endcsname{\reviewed{HL}}
\expandafter\def\csname GW230610_061439_PARTINSTRUMENTS\endcsname{\reviewed{HL}}
\expandafter\def\csname GW230615_160825_PARTINSTRUMENTS\endcsname{\reviewed{HL}}
\expandafter\def\csname GW230618_102550_PARTINSTRUMENTS\endcsname{\reviewed{HL}}
\expandafter\def\csname GW230624_113103_PARTINSTRUMENTS\endcsname{\reviewed{HL}}
\expandafter\def\csname GW230624_214944_PARTINSTRUMENTS\endcsname{\reviewed{H}}
\expandafter\def\csname GW230625_211655_PARTINSTRUMENTS\endcsname{\reviewed{HL}}
\expandafter\def\csname GW230627_015337_PARTINSTRUMENTS\endcsname{\reviewed{HL}}
\expandafter\def\csname GW230628_231200_PARTINSTRUMENTS\endcsname{\reviewed{HL}}
\expandafter\def\csname GW230630_070659_PARTINSTRUMENTS\endcsname{\reviewed{HL}}
\expandafter\def\csname GW230630_125806_PARTINSTRUMENTS\endcsname{\reviewed{HL}}
\expandafter\def\csname GW230630_234532_PARTINSTRUMENTS\endcsname{\reviewed{HL}}
\expandafter\def\csname GW230702_162025_PARTINSTRUMENTS\endcsname{\reviewed{HL}}
\expandafter\def\csname GW230702_185453_PARTINSTRUMENTS\endcsname{\reviewed{HL}}
\expandafter\def\csname GW230704_021211_PARTINSTRUMENTS\endcsname{\reviewed{HL}}
\expandafter\def\csname GW230704_212616_PARTINSTRUMENTS\endcsname{\reviewed{HL}}
\expandafter\def\csname GW230706_104333_PARTINSTRUMENTS\endcsname{\reviewed{HL}}
\expandafter\def\csname GW230707_124047_PARTINSTRUMENTS\endcsname{\reviewed{HL}}
\expandafter\def\csname GW230708_053705_PARTINSTRUMENTS\endcsname{\reviewed{HL}}
\expandafter\def\csname GW230708_071859_PARTINSTRUMENTS\endcsname{\reviewed{HL}}
\expandafter\def\csname GW230708_230935_PARTINSTRUMENTS\endcsname{\reviewed{HL}}
\expandafter\def\csname GW230709_063445_PARTINSTRUMENTS\endcsname{\reviewed{HL}}
\expandafter\def\csname GW230709_122727_PARTINSTRUMENTS\endcsname{\reviewed{HL}}
\expandafter\def\csname GW230712_090405_PARTINSTRUMENTS\endcsname{\reviewed{HL}}
\expandafter\def\csname GW230717_102139_PARTINSTRUMENTS\endcsname{\reviewed{HL}}
\expandafter\def\csname GW230721_222634_PARTINSTRUMENTS\endcsname{\reviewed{HL}}
\expandafter\def\csname GW230723_084820_PARTINSTRUMENTS\endcsname{\reviewed{HL}}
\expandafter\def\csname GW230723_101834_PARTINSTRUMENTS\endcsname{\reviewed{HL}}
\expandafter\def\csname GW230726_002940_PARTINSTRUMENTS\endcsname{\reviewed{L}}
\expandafter\def\csname GW230728_083628_PARTINSTRUMENTS\endcsname{\reviewed{HL}}
\expandafter\def\csname GW230729_082317_PARTINSTRUMENTS\endcsname{\reviewed{HL}}
\expandafter\def\csname GW230731_215307_PARTINSTRUMENTS\endcsname{\reviewed{HL}}
\expandafter\def\csname GW230803_033412_PARTINSTRUMENTS\endcsname{\reviewed{HL}}
\expandafter\def\csname GW230805_034249_PARTINSTRUMENTS\endcsname{\reviewed{HL}}
\expandafter\def\csname GW230806_204041_PARTINSTRUMENTS\endcsname{\reviewed{HL}}
\expandafter\def\csname GW230807_205045_PARTINSTRUMENTS\endcsname{\reviewed{HL}}
\expandafter\def\csname GW230811_032116_PARTINSTRUMENTS\endcsname{\reviewed{HL}}
\expandafter\def\csname GW230814_061920_PARTINSTRUMENTS\endcsname{\reviewed{HL}}
\expandafter\def\csname GW230814_230901_PARTINSTRUMENTS\endcsname{\reviewed{L}}
\expandafter\def\csname GW230817_212349_PARTINSTRUMENTS\endcsname{\reviewed{HL}}
\expandafter\def\csname GW230819_171910_PARTINSTRUMENTS\endcsname{\reviewed{HL}}
\expandafter\def\csname GW230820_212515_PARTINSTRUMENTS\endcsname{\reviewed{HL}}
\expandafter\def\csname GW230822_230337_PARTINSTRUMENTS\endcsname{\reviewed{HL}}
\expandafter\def\csname GW230823_142524_PARTINSTRUMENTS\endcsname{\reviewed{HL}}
\expandafter\def\csname GW230824_033047_PARTINSTRUMENTS\endcsname{\reviewed{HL}}
\expandafter\def\csname GW230824_135331_PARTINSTRUMENTS\endcsname{\reviewed{HL}}
\expandafter\def\csname GW230825_041334_PARTINSTRUMENTS\endcsname{\reviewed{HL}}
\expandafter\def\csname GW230830_064744_PARTINSTRUMENTS\endcsname{\reviewed{HL}}
\expandafter\def\csname GW230831_015414_PARTINSTRUMENTS\endcsname{\reviewed{HL}}
\expandafter\def\csname GW230831_134621_PARTINSTRUMENTS\endcsname{\reviewed{HL}}
\expandafter\def\csname GW230902_122814_PARTINSTRUMENTS\endcsname{\reviewed{HL}}
\expandafter\def\csname GW230902_150325_PARTINSTRUMENTS\endcsname{\reviewed{HL}}
\expandafter\def\csname GW230902_172430_PARTINSTRUMENTS\endcsname{\reviewed{HL}}
\expandafter\def\csname GW230902_224555_PARTINSTRUMENTS\endcsname{\reviewed{HL}}
\expandafter\def\csname GW230904_051013_PARTINSTRUMENTS\endcsname{\reviewed{HL}}
\expandafter\def\csname GW230904_152545_PARTINSTRUMENTS\endcsname{\reviewed{HL}}
\expandafter\def\csname GW230911_195324_PARTINSTRUMENTS\endcsname{\reviewed{H}}
\expandafter\def\csname GW230914_111401_PARTINSTRUMENTS\endcsname{\reviewed{HL}}
\expandafter\def\csname GW230919_215712_PARTINSTRUMENTS\endcsname{\reviewed{HL}}
\expandafter\def\csname GW230920_064709_PARTINSTRUMENTS\endcsname{\reviewed{HL}}
\expandafter\def\csname GW230920_071124_PARTINSTRUMENTS\endcsname{\reviewed{HL}}
\expandafter\def\csname GW230922_020344_PARTINSTRUMENTS\endcsname{\reviewed{HL}}
\expandafter\def\csname GW230922_040658_PARTINSTRUMENTS\endcsname{\reviewed{HL}}
\expandafter\def\csname GW230924_124453_PARTINSTRUMENTS\endcsname{\reviewed{HL}}
\expandafter\def\csname GW230925_143957_PARTINSTRUMENTS\endcsname{\reviewed{HL}}
\expandafter\def\csname GW230927_043729_PARTINSTRUMENTS\endcsname{\reviewed{HL}}
\expandafter\def\csname GW230927_153832_PARTINSTRUMENTS\endcsname{\reviewed{HL}}
\expandafter\def\csname GW230928_215827_PARTINSTRUMENTS\endcsname{\reviewed{HL}}
\expandafter\def\csname GW230930_110730_PARTINSTRUMENTS\endcsname{\reviewed{HL}}
\expandafter\def\csname GW231001_140220_PARTINSTRUMENTS\endcsname{\reviewed{HL}}
\expandafter\def\csname GW231002_143916_PARTINSTRUMENTS\endcsname{\reviewed{HL}}
\expandafter\def\csname GW231004_232346_PARTINSTRUMENTS\endcsname{\reviewed{HL}}
\expandafter\def\csname GW231005_021030_PARTINSTRUMENTS\endcsname{\reviewed{HL}}
\expandafter\def\csname GW231005_091549_PARTINSTRUMENTS\endcsname{\reviewed{HL}}
\expandafter\def\csname GW231005_144455_PARTINSTRUMENTS\endcsname{\reviewed{HL}}
\expandafter\def\csname GW231007_134720_PARTINSTRUMENTS\endcsname{\reviewed{HL}}
\expandafter\def\csname GW231008_142521_PARTINSTRUMENTS\endcsname{\reviewed{HL}}
\expandafter\def\csname GW231013_135504_PARTINSTRUMENTS\endcsname{\reviewed{HL}}
\expandafter\def\csname GW231014_040532_PARTINSTRUMENTS\endcsname{\reviewed{HL}}
\expandafter\def\csname GW231018_233037_PARTINSTRUMENTS\endcsname{\reviewed{HL}}
\expandafter\def\csname GW231020_142947_PARTINSTRUMENTS\endcsname{\reviewed{HL}}
\expandafter\def\csname GW231024_023603_PARTINSTRUMENTS\endcsname{\reviewed{HL}}
\expandafter\def\csname GW231025_142306_PARTINSTRUMENTS\endcsname{\reviewed{HL}}
\expandafter\def\csname GW231026_130704_PARTINSTRUMENTS\endcsname{\reviewed{HL}}
\expandafter\def\csname GW231028_153006_PARTINSTRUMENTS\endcsname{\reviewed{HL}}
\expandafter\def\csname GW231029_111508_PARTINSTRUMENTS\endcsname{\reviewed{L}}
\expandafter\def\csname GW231102_052214_PARTINSTRUMENTS\endcsname{\reviewed{HL}}
\expandafter\def\csname GW231102_071736_PARTINSTRUMENTS\endcsname{\reviewed{HL}}
\expandafter\def\csname GW231102_232433_PARTINSTRUMENTS\endcsname{\reviewed{HL}}
\expandafter\def\csname GW231104_133418_PARTINSTRUMENTS\endcsname{\reviewed{HL}}
\expandafter\def\csname GW231108_125142_PARTINSTRUMENTS\endcsname{\reviewed{HL}}
\expandafter\def\csname GW231110_040320_PARTINSTRUMENTS\endcsname{\reviewed{HL}}
\expandafter\def\csname GW231113_062050_PARTINSTRUMENTS\endcsname{\reviewed{HL}}
\expandafter\def\csname GW231113_112825_PARTINSTRUMENTS\endcsname{\reviewed{HL}}
\expandafter\def\csname GW231113_122623_PARTINSTRUMENTS\endcsname{\reviewed{HL}}
\expandafter\def\csname GW231113_150041_PARTINSTRUMENTS\endcsname{\reviewed{HL}}
\expandafter\def\csname GW231113_200417_PARTINSTRUMENTS\endcsname{\reviewed{HL}}
\expandafter\def\csname GW231114_043211_PARTINSTRUMENTS\endcsname{\reviewed{HL}}
\expandafter\def\csname GW231118_005626_PARTINSTRUMENTS\endcsname{\reviewed{HL}}
\expandafter\def\csname GW231118_071402_PARTINSTRUMENTS\endcsname{\reviewed{HL}}
\expandafter\def\csname GW231118_090602_PARTINSTRUMENTS\endcsname{\reviewed{HL}}
\expandafter\def\csname GW231119_075248_PARTINSTRUMENTS\endcsname{\reviewed{HL}}
\expandafter\def\csname GW231120_022103_PARTINSTRUMENTS\endcsname{\reviewed{HL}}
\expandafter\def\csname GW231123_135430_PARTINSTRUMENTS\endcsname{\reviewed{HL}}
\expandafter\def\csname GW231126_010928_PARTINSTRUMENTS\endcsname{\reviewed{HL}}
\expandafter\def\csname GW231127_061546_PARTINSTRUMENTS\endcsname{\reviewed{HL}}
\expandafter\def\csname GW231127_165300_PARTINSTRUMENTS\endcsname{\reviewed{HL}}
\expandafter\def\csname GW231129_081745_PARTINSTRUMENTS\endcsname{\reviewed{HL}}
\expandafter\def\csname GW231204_090648_PARTINSTRUMENTS\endcsname{\reviewed{HL}}
\expandafter\def\csname GW231206_010629_PARTINSTRUMENTS\endcsname{\reviewed{HL}}
\expandafter\def\csname GW231206_233134_PARTINSTRUMENTS\endcsname{\reviewed{HL}}
\expandafter\def\csname GW231206_233901_PARTINSTRUMENTS\endcsname{\reviewed{HL}}
\expandafter\def\csname GW231213_111417_PARTINSTRUMENTS\endcsname{\reviewed{HL}}
\expandafter\def\csname GW231220_173406_PARTINSTRUMENTS\endcsname{\reviewed{HL}}
\expandafter\def\csname GW231221_135041_PARTINSTRUMENTS\endcsname{\reviewed{HL}}
\expandafter\def\csname GW231223_032836_PARTINSTRUMENTS\endcsname{\reviewed{HL}}
\expandafter\def\csname GW231223_075055_PARTINSTRUMENTS\endcsname{\reviewed{HL}}
\expandafter\def\csname GW231223_202619_PARTINSTRUMENTS\endcsname{\reviewed{H}}
\expandafter\def\csname GW231224_024321_PARTINSTRUMENTS\endcsname{\reviewed{HL}}
\expandafter\def\csname GW231226_101520_PARTINSTRUMENTS\endcsname{\reviewed{HL}}
\expandafter\def\csname GW231230_170116_PARTINSTRUMENTS\endcsname{\reviewed{HL}}
\expandafter\def\csname GW231231_120147_PARTINSTRUMENTS\endcsname{\reviewed{HL}}
\expandafter\def\csname GW231231_154016_PARTINSTRUMENTS\endcsname{\reviewed{H}}
\expandafter\def\csname GW240104_164932_PARTINSTRUMENTS\endcsname{\reviewed{H}}
\expandafter\def\csname GW240105_151143_PARTINSTRUMENTS\endcsname{\reviewed{H}}
\expandafter\def\csname GW240107_013215_PARTINSTRUMENTS\endcsname{\reviewed{HL}}
\expandafter\def\csname GW240109_050431_PARTINSTRUMENTS\endcsname{\reviewed{H}}

\expandafter\def\csname GW230517_044807_NEWEVENTLIST\endcsname{\reviewed{GW230517_044807}}
\expandafter\def\csname GW230531_141100_NEWEVENTLIST\endcsname{\reviewed{GW230531_141100}}
\expandafter\def\csname GW230603_174756_NEWEVENTLIST\endcsname{\reviewed{GW230603_174756}}
\expandafter\def\csname GW230606_024545_NEWEVENTLIST\endcsname{\reviewed{GW230606_024545}}
\expandafter\def\csname GW230610_061439_NEWEVENTLIST\endcsname{\reviewed{GW230610_061439}}
\expandafter\def\csname GW230630_070659_NEWEVENTLIST\endcsname{\reviewed{GW230630_070659}}
\expandafter\def\csname GW230702_162025_NEWEVENTLIST\endcsname{\reviewed{GW230702_162025}}
\expandafter\def\csname GW230902_122814_NEWEVENTLIST\endcsname{\reviewed{GW230902_122814}}
\expandafter\def\csname GW231005_144455_NEWEVENTLIST\endcsname{\reviewed{GW231005_144455}}
\expandafter\def\csname GW240105_151143_NEWEVENTLIST\endcsname{\reviewed{GW240105_151143}}

\expandafter\def\csname S230708z_MISSEDPUBLICEVENTFAR\endcsname{\reviewed{\ensuremath{2.2}}}
\expandafter\def\csname S230802aq_MISSEDPUBLICEVENTFAR\endcsname{\reviewed{\ensuremath{0.70}}}
\expandafter\def\csname S230807f_MISSEDPUBLICEVENTFAR\endcsname{\reviewed{\ensuremath{2.3}}}
\expandafter\def\csname S230822bm_MISSEDPUBLICEVENTFAR\endcsname{\reviewed{\ensuremath{0.82}}}
\expandafter\def\csname S230920ap_MISSEDPUBLICEVENTFAR\endcsname{\reviewed{\ensuremath{490}}}
\expandafter\def\csname S231020bw_MISSEDPUBLICEVENTFAR\endcsname{\reviewed{\ensuremath{0.011}}}

\expandafter\def\csname GW230517_044807_EVENTNAMEBOLD\endcsname{\reviewed{\bfseries}}
\expandafter\def\csname GW230518_125908_EVENTNAMEBOLD\endcsname{\reviewed{}}
\expandafter\def\csname GW230528_145129_EVENTNAMEBOLD\endcsname{\reviewed{}}
\expandafter\def\csname GW230529_181500_EVENTNAMEBOLD\endcsname{\reviewed{}}
\expandafter\def\csname GW230531_141100_EVENTNAMEBOLD\endcsname{\reviewed{\bfseries}}
\expandafter\def\csname GW230601_224134_EVENTNAMEBOLD\endcsname{\reviewed{}}
\expandafter\def\csname GW230603_174756_EVENTNAMEBOLD\endcsname{\reviewed{\bfseries}}
\expandafter\def\csname GW230605_065343_EVENTNAMEBOLD\endcsname{\reviewed{}}
\expandafter\def\csname GW230606_004305_EVENTNAMEBOLD\endcsname{\reviewed{}}
\expandafter\def\csname GW230606_024545_EVENTNAMEBOLD\endcsname{\reviewed{\bfseries}}
\expandafter\def\csname GW230606_065320_EVENTNAMEBOLD\endcsname{\reviewed{}}
\expandafter\def\csname GW230608_205047_EVENTNAMEBOLD\endcsname{\reviewed{}}
\expandafter\def\csname GW230609_010824_EVENTNAMEBOLD\endcsname{\reviewed{}}
\expandafter\def\csname GW230609_064958_EVENTNAMEBOLD\endcsname{\reviewed{}}
\expandafter\def\csname GW230610_061439_EVENTNAMEBOLD\endcsname{\reviewed{\bfseries}}
\expandafter\def\csname GW230615_160825_EVENTNAMEBOLD\endcsname{\reviewed{}}
\expandafter\def\csname GW230618_102550_EVENTNAMEBOLD\endcsname{\reviewed{}}
\expandafter\def\csname GW230624_113103_EVENTNAMEBOLD\endcsname{\reviewed{}}
\expandafter\def\csname GW230624_214944_EVENTNAMEBOLD\endcsname{\reviewed{}}
\expandafter\def\csname GW230625_211655_EVENTNAMEBOLD\endcsname{\reviewed{}}
\expandafter\def\csname GW230627_015337_EVENTNAMEBOLD\endcsname{\reviewed{}}
\expandafter\def\csname GW230628_231200_EVENTNAMEBOLD\endcsname{\reviewed{}}
\expandafter\def\csname GW230630_070659_EVENTNAMEBOLD\endcsname{\reviewed{\bfseries}}
\expandafter\def\csname GW230630_125806_EVENTNAMEBOLD\endcsname{\reviewed{}}
\expandafter\def\csname GW230630_234532_EVENTNAMEBOLD\endcsname{\reviewed{}}
\expandafter\def\csname GW230702_162025_EVENTNAMEBOLD\endcsname{\reviewed{\bfseries}}
\expandafter\def\csname GW230702_185453_EVENTNAMEBOLD\endcsname{\reviewed{}}
\expandafter\def\csname GW230704_021211_EVENTNAMEBOLD\endcsname{\reviewed{}}
\expandafter\def\csname GW230704_212616_EVENTNAMEBOLD\endcsname{\reviewed{}}
\expandafter\def\csname GW230706_104333_EVENTNAMEBOLD\endcsname{\reviewed{}}
\expandafter\def\csname GW230707_124047_EVENTNAMEBOLD\endcsname{\reviewed{}}
\expandafter\def\csname GW230708_053705_EVENTNAMEBOLD\endcsname{\reviewed{}}
\expandafter\def\csname GW230708_071859_EVENTNAMEBOLD\endcsname{\reviewed{}}
\expandafter\def\csname GW230708_230935_EVENTNAMEBOLD\endcsname{\reviewed{}}
\expandafter\def\csname GW230709_063445_EVENTNAMEBOLD\endcsname{\reviewed{}}
\expandafter\def\csname GW230709_122727_EVENTNAMEBOLD\endcsname{\reviewed{}}
\expandafter\def\csname GW230712_090405_EVENTNAMEBOLD\endcsname{\reviewed{}}
\expandafter\def\csname GW230717_102139_EVENTNAMEBOLD\endcsname{\reviewed{}}
\expandafter\def\csname GW230721_222634_EVENTNAMEBOLD\endcsname{\reviewed{}}
\expandafter\def\csname GW230723_084820_EVENTNAMEBOLD\endcsname{\reviewed{}}
\expandafter\def\csname GW230723_101834_EVENTNAMEBOLD\endcsname{\reviewed{}}
\expandafter\def\csname GW230726_002940_EVENTNAMEBOLD\endcsname{\reviewed{}}
\expandafter\def\csname GW230728_083628_EVENTNAMEBOLD\endcsname{\reviewed{}}
\expandafter\def\csname GW230729_082317_EVENTNAMEBOLD\endcsname{\reviewed{}}
\expandafter\def\csname GW230731_215307_EVENTNAMEBOLD\endcsname{\reviewed{}}
\expandafter\def\csname GW230803_033412_EVENTNAMEBOLD\endcsname{\reviewed{}}
\expandafter\def\csname GW230805_034249_EVENTNAMEBOLD\endcsname{\reviewed{}}
\expandafter\def\csname GW230806_204041_EVENTNAMEBOLD\endcsname{\reviewed{}}
\expandafter\def\csname GW230807_205045_EVENTNAMEBOLD\endcsname{\reviewed{}}
\expandafter\def\csname GW230811_032116_EVENTNAMEBOLD\endcsname{\reviewed{}}
\expandafter\def\csname GW230814_061920_EVENTNAMEBOLD\endcsname{\reviewed{}}
\expandafter\def\csname GW230814_230901_EVENTNAMEBOLD\endcsname{\reviewed{}}
\expandafter\def\csname GW230817_212349_EVENTNAMEBOLD\endcsname{\reviewed{}}
\expandafter\def\csname GW230819_171910_EVENTNAMEBOLD\endcsname{\reviewed{}}
\expandafter\def\csname GW230820_212515_EVENTNAMEBOLD\endcsname{\reviewed{}}
\expandafter\def\csname GW230822_230337_EVENTNAMEBOLD\endcsname{\reviewed{}}
\expandafter\def\csname GW230823_142524_EVENTNAMEBOLD\endcsname{\reviewed{}}
\expandafter\def\csname GW230824_033047_EVENTNAMEBOLD\endcsname{\reviewed{}}
\expandafter\def\csname GW230824_135331_EVENTNAMEBOLD\endcsname{\reviewed{}}
\expandafter\def\csname GW230825_041334_EVENTNAMEBOLD\endcsname{\reviewed{}}
\expandafter\def\csname GW230830_064744_EVENTNAMEBOLD\endcsname{\reviewed{}}
\expandafter\def\csname GW230831_015414_EVENTNAMEBOLD\endcsname{\reviewed{}}
\expandafter\def\csname GW230831_134621_EVENTNAMEBOLD\endcsname{\reviewed{}}
\expandafter\def\csname GW230902_122814_EVENTNAMEBOLD\endcsname{\reviewed{\bfseries}}
\expandafter\def\csname GW230902_150325_EVENTNAMEBOLD\endcsname{\reviewed{}}
\expandafter\def\csname GW230902_172430_EVENTNAMEBOLD\endcsname{\reviewed{}}
\expandafter\def\csname GW230902_224555_EVENTNAMEBOLD\endcsname{\reviewed{}}
\expandafter\def\csname GW230904_051013_EVENTNAMEBOLD\endcsname{\reviewed{}}
\expandafter\def\csname GW230904_152545_EVENTNAMEBOLD\endcsname{\reviewed{}}
\expandafter\def\csname GW230911_195324_EVENTNAMEBOLD\endcsname{\reviewed{}}
\expandafter\def\csname GW230914_111401_EVENTNAMEBOLD\endcsname{\reviewed{}}
\expandafter\def\csname GW230919_215712_EVENTNAMEBOLD\endcsname{\reviewed{}}
\expandafter\def\csname GW230920_064709_EVENTNAMEBOLD\endcsname{\reviewed{}}
\expandafter\def\csname GW230920_071124_EVENTNAMEBOLD\endcsname{\reviewed{}}
\expandafter\def\csname GW230922_020344_EVENTNAMEBOLD\endcsname{\reviewed{}}
\expandafter\def\csname GW230922_040658_EVENTNAMEBOLD\endcsname{\reviewed{}}
\expandafter\def\csname GW230924_124453_EVENTNAMEBOLD\endcsname{\reviewed{}}
\expandafter\def\csname GW230925_143957_EVENTNAMEBOLD\endcsname{\reviewed{}}
\expandafter\def\csname GW230927_043729_EVENTNAMEBOLD\endcsname{\reviewed{}}
\expandafter\def\csname GW230927_153832_EVENTNAMEBOLD\endcsname{\reviewed{}}
\expandafter\def\csname GW230928_215827_EVENTNAMEBOLD\endcsname{\reviewed{}}
\expandafter\def\csname GW230930_110730_EVENTNAMEBOLD\endcsname{\reviewed{}}
\expandafter\def\csname GW231001_140220_EVENTNAMEBOLD\endcsname{\reviewed{}}
\expandafter\def\csname GW231002_143916_EVENTNAMEBOLD\endcsname{\reviewed{}}
\expandafter\def\csname GW231004_232346_EVENTNAMEBOLD\endcsname{\reviewed{}}
\expandafter\def\csname GW231005_021030_EVENTNAMEBOLD\endcsname{\reviewed{}}
\expandafter\def\csname GW231005_091549_EVENTNAMEBOLD\endcsname{\reviewed{}}
\expandafter\def\csname GW231005_144455_EVENTNAMEBOLD\endcsname{\reviewed{\bfseries}}
\expandafter\def\csname GW231007_134720_EVENTNAMEBOLD\endcsname{\reviewed{}}
\expandafter\def\csname GW231008_142521_EVENTNAMEBOLD\endcsname{\reviewed{}}
\expandafter\def\csname GW231013_135504_EVENTNAMEBOLD\endcsname{\reviewed{}}
\expandafter\def\csname GW231014_040532_EVENTNAMEBOLD\endcsname{\reviewed{}}
\expandafter\def\csname GW231018_233037_EVENTNAMEBOLD\endcsname{\reviewed{}}
\expandafter\def\csname GW231020_142947_EVENTNAMEBOLD\endcsname{\reviewed{}}
\expandafter\def\csname GW231024_023603_EVENTNAMEBOLD\endcsname{\reviewed{}}
\expandafter\def\csname GW231025_142306_EVENTNAMEBOLD\endcsname{\reviewed{}}
\expandafter\def\csname GW231026_130704_EVENTNAMEBOLD\endcsname{\reviewed{}}
\expandafter\def\csname GW231028_153006_EVENTNAMEBOLD\endcsname{\reviewed{}}
\expandafter\def\csname GW231029_111508_EVENTNAMEBOLD\endcsname{\reviewed{}}
\expandafter\def\csname GW231102_052214_EVENTNAMEBOLD\endcsname{\reviewed{}}
\expandafter\def\csname GW231102_071736_EVENTNAMEBOLD\endcsname{\reviewed{}}
\expandafter\def\csname GW231102_232433_EVENTNAMEBOLD\endcsname{\reviewed{}}
\expandafter\def\csname GW231104_133418_EVENTNAMEBOLD\endcsname{\reviewed{}}
\expandafter\def\csname GW231108_125142_EVENTNAMEBOLD\endcsname{\reviewed{}}
\expandafter\def\csname GW231110_040320_EVENTNAMEBOLD\endcsname{\reviewed{}}
\expandafter\def\csname GW231113_062050_EVENTNAMEBOLD\endcsname{\reviewed{}}
\expandafter\def\csname GW231113_112825_EVENTNAMEBOLD\endcsname{\reviewed{}}
\expandafter\def\csname GW231113_122623_EVENTNAMEBOLD\endcsname{\reviewed{}}
\expandafter\def\csname GW231113_150041_EVENTNAMEBOLD\endcsname{\reviewed{}}
\expandafter\def\csname GW231113_200417_EVENTNAMEBOLD\endcsname{\reviewed{}}
\expandafter\def\csname GW231114_043211_EVENTNAMEBOLD\endcsname{\reviewed{}}
\expandafter\def\csname GW231118_005626_EVENTNAMEBOLD\endcsname{\reviewed{}}
\expandafter\def\csname GW231118_071402_EVENTNAMEBOLD\endcsname{\reviewed{}}
\expandafter\def\csname GW231118_090602_EVENTNAMEBOLD\endcsname{\reviewed{}}
\expandafter\def\csname GW231119_075248_EVENTNAMEBOLD\endcsname{\reviewed{}}
\expandafter\def\csname GW231120_022103_EVENTNAMEBOLD\endcsname{\reviewed{}}
\expandafter\def\csname GW231123_135430_EVENTNAMEBOLD\endcsname{\reviewed{}}
\expandafter\def\csname GW231126_010928_EVENTNAMEBOLD\endcsname{\reviewed{}}
\expandafter\def\csname GW231127_061546_EVENTNAMEBOLD\endcsname{\reviewed{}}
\expandafter\def\csname GW231127_165300_EVENTNAMEBOLD\endcsname{\reviewed{}}
\expandafter\def\csname GW231129_081745_EVENTNAMEBOLD\endcsname{\reviewed{}}
\expandafter\def\csname GW231204_090648_EVENTNAMEBOLD\endcsname{\reviewed{}}
\expandafter\def\csname GW231206_010629_EVENTNAMEBOLD\endcsname{\reviewed{}}
\expandafter\def\csname GW231206_233134_EVENTNAMEBOLD\endcsname{\reviewed{}}
\expandafter\def\csname GW231206_233901_EVENTNAMEBOLD\endcsname{\reviewed{}}
\expandafter\def\csname GW231213_111417_EVENTNAMEBOLD\endcsname{\reviewed{}}
\expandafter\def\csname GW231220_173406_EVENTNAMEBOLD\endcsname{\reviewed{}}
\expandafter\def\csname GW231221_135041_EVENTNAMEBOLD\endcsname{\reviewed{}}
\expandafter\def\csname GW231223_032836_EVENTNAMEBOLD\endcsname{\reviewed{}}
\expandafter\def\csname GW231223_075055_EVENTNAMEBOLD\endcsname{\reviewed{}}
\expandafter\def\csname GW231223_202619_EVENTNAMEBOLD\endcsname{\reviewed{}}
\expandafter\def\csname GW231224_024321_EVENTNAMEBOLD\endcsname{\reviewed{}}
\expandafter\def\csname GW231226_101520_EVENTNAMEBOLD\endcsname{\reviewed{}}
\expandafter\def\csname GW231230_170116_EVENTNAMEBOLD\endcsname{\reviewed{}}
\expandafter\def\csname GW231231_120147_EVENTNAMEBOLD\endcsname{\reviewed{}}
\expandafter\def\csname GW231231_154016_EVENTNAMEBOLD\endcsname{\reviewed{}}
\expandafter\def\csname GW240104_164932_EVENTNAMEBOLD\endcsname{\reviewed{}}
\expandafter\def\csname GW240105_151143_EVENTNAMEBOLD\endcsname{\reviewed{\bfseries}}
\expandafter\def\csname GW240107_013215_EVENTNAMEBOLD\endcsname{\reviewed{}}
\expandafter\def\csname GW240109_050431_EVENTNAMEBOLD\endcsname{\reviewed{}}

\expandafter\def\csname GW230517_044807_MAXPASTRO\endcsname{\reviewed{0.62}}
\expandafter\def\csname GW230518_125908_MAXPASTRO\endcsname{\reviewed{\ensuremath{>0.99}}}
\expandafter\def\csname GW230528_145129_MAXPASTRO\endcsname{\reviewed{0.50}}
\expandafter\def\csname GW230529_181500_MAXPASTRO\endcsname{\reviewed{\ensuremath{>0.99}}}
\expandafter\def\csname GW230531_141100_MAXPASTRO\endcsname{\reviewed{0.72}}
\expandafter\def\csname GW230601_224134_MAXPASTRO\endcsname{\reviewed{\ensuremath{>0.99}}}
\expandafter\def\csname GW230603_174756_MAXPASTRO\endcsname{\reviewed{0.79}}
\expandafter\def\csname GW230605_065343_MAXPASTRO\endcsname{\reviewed{\ensuremath{>0.99}}}
\expandafter\def\csname GW230606_004305_MAXPASTRO\endcsname{\reviewed{\ensuremath{>0.99}}}
\expandafter\def\csname GW230606_024545_MAXPASTRO\endcsname{\reviewed{0.88}}
\expandafter\def\csname GW230606_065320_MAXPASTRO\endcsname{\reviewed{0.64}}
\expandafter\def\csname GW230608_205047_MAXPASTRO\endcsname{\reviewed{\ensuremath{>0.99}}}
\expandafter\def\csname GW230609_010824_MAXPASTRO\endcsname{\reviewed{0.85}}
\expandafter\def\csname GW230609_064958_MAXPASTRO\endcsname{\reviewed{\ensuremath{>0.99}}}
\expandafter\def\csname GW230610_061439_MAXPASTRO\endcsname{\reviewed{0.53}}
\expandafter\def\csname GW230615_160825_MAXPASTRO\endcsname{\reviewed{0.76}}
\expandafter\def\csname GW230618_102550_MAXPASTRO\endcsname{\reviewed{0.60}}
\expandafter\def\csname GW230624_113103_MAXPASTRO\endcsname{\reviewed{\ensuremath{>0.99}}}
\expandafter\def\csname GW230624_214944_MAXPASTRO\endcsname{\reviewed{0.74}}
\expandafter\def\csname GW230625_211655_MAXPASTRO\endcsname{\reviewed{0.61}}
\expandafter\def\csname GW230627_015337_MAXPASTRO\endcsname{\reviewed{\ensuremath{>0.99}}}
\expandafter\def\csname GW230628_231200_MAXPASTRO\endcsname{\reviewed{\ensuremath{>0.99}}}
\expandafter\def\csname GW230630_070659_MAXPASTRO\endcsname{\reviewed{0.96}}
\expandafter\def\csname GW230630_125806_MAXPASTRO\endcsname{\reviewed{\ensuremath{>0.99}}}
\expandafter\def\csname GW230630_234532_MAXPASTRO\endcsname{\reviewed{\ensuremath{>0.99}}}
\expandafter\def\csname GW230702_162025_MAXPASTRO\endcsname{\reviewed{0.60}}
\expandafter\def\csname GW230702_185453_MAXPASTRO\endcsname{\reviewed{\ensuremath{>0.99}}}
\expandafter\def\csname GW230704_021211_MAXPASTRO\endcsname{\reviewed{\ensuremath{>0.99}}}
\expandafter\def\csname GW230704_212616_MAXPASTRO\endcsname{\reviewed{0.93}}
\expandafter\def\csname GW230706_104333_MAXPASTRO\endcsname{\reviewed{0.99}}
\expandafter\def\csname GW230707_124047_MAXPASTRO\endcsname{\reviewed{\ensuremath{>0.99}}}
\expandafter\def\csname GW230708_053705_MAXPASTRO\endcsname{\reviewed{\ensuremath{>0.99}}}
\expandafter\def\csname GW230708_071859_MAXPASTRO\endcsname{\reviewed{0.89}}
\expandafter\def\csname GW230708_230935_MAXPASTRO\endcsname{\reviewed{\ensuremath{>0.99}}}
\expandafter\def\csname GW230709_063445_MAXPASTRO\endcsname{\reviewed{0.80}}
\expandafter\def\csname GW230709_122727_MAXPASTRO\endcsname{\reviewed{\ensuremath{>0.99}}}
\expandafter\def\csname GW230712_090405_MAXPASTRO\endcsname{\reviewed{\ensuremath{>0.99}}}
\expandafter\def\csname GW230717_102139_MAXPASTRO\endcsname{\reviewed{0.67}}
\expandafter\def\csname GW230721_222634_MAXPASTRO\endcsname{\reviewed{0.73}}
\expandafter\def\csname GW230723_084820_MAXPASTRO\endcsname{\reviewed{0.65}}
\expandafter\def\csname GW230723_101834_MAXPASTRO\endcsname{\reviewed{\ensuremath{>0.99}}}
\expandafter\def\csname GW230726_002940_MAXPASTRO\endcsname{\reviewed{\ensuremath{>0.99}}}
\expandafter\def\csname GW230728_083628_MAXPASTRO\endcsname{\reviewed{0.89}}
\expandafter\def\csname GW230729_082317_MAXPASTRO\endcsname{\reviewed{0.98}}
\expandafter\def\csname GW230731_215307_MAXPASTRO\endcsname{\reviewed{\ensuremath{>0.99}}}
\expandafter\def\csname GW230803_033412_MAXPASTRO\endcsname{\reviewed{\ensuremath{>0.99}}}
\expandafter\def\csname GW230805_034249_MAXPASTRO\endcsname{\reviewed{\ensuremath{>0.99}}}
\expandafter\def\csname GW230806_204041_MAXPASTRO\endcsname{\reviewed{\ensuremath{>0.99}}}
\expandafter\def\csname GW230807_205045_MAXPASTRO\endcsname{\reviewed{0.82}}
\expandafter\def\csname GW230811_032116_MAXPASTRO\endcsname{\reviewed{\ensuremath{>0.99}}}
\expandafter\def\csname GW230814_061920_MAXPASTRO\endcsname{\reviewed{\ensuremath{>0.99}}}
\expandafter\def\csname GW230814_230901_MAXPASTRO\endcsname{\reviewed{\ensuremath{>0.99}}}
\expandafter\def\csname GW230817_212349_MAXPASTRO\endcsname{\reviewed{0.86}}
\expandafter\def\csname GW230819_171910_MAXPASTRO\endcsname{\reviewed{\ensuremath{>0.99}}}
\expandafter\def\csname GW230820_212515_MAXPASTRO\endcsname{\reviewed{0.98}}
\expandafter\def\csname GW230822_230337_MAXPASTRO\endcsname{\reviewed{0.89}}
\expandafter\def\csname GW230823_142524_MAXPASTRO\endcsname{\reviewed{0.86}}
\expandafter\def\csname GW230824_033047_MAXPASTRO\endcsname{\reviewed{\ensuremath{>0.99}}}
\expandafter\def\csname GW230824_135331_MAXPASTRO\endcsname{\reviewed{0.58}}
\expandafter\def\csname GW230825_041334_MAXPASTRO\endcsname{\reviewed{0.99}}
\expandafter\def\csname GW230830_064744_MAXPASTRO\endcsname{\reviewed{0.80}}
\expandafter\def\csname GW230831_015414_MAXPASTRO\endcsname{\reviewed{\ensuremath{>0.99}}}
\expandafter\def\csname GW230831_134621_MAXPASTRO\endcsname{\reviewed{0.80}}
\expandafter\def\csname GW230902_122814_MAXPASTRO\endcsname{\reviewed{0.84}}
\expandafter\def\csname GW230902_150325_MAXPASTRO\endcsname{\reviewed{0.65}}
\expandafter\def\csname GW230902_172430_MAXPASTRO\endcsname{\reviewed{0.60}}
\expandafter\def\csname GW230902_224555_MAXPASTRO\endcsname{\reviewed{0.51}}
\expandafter\def\csname GW230904_051013_MAXPASTRO\endcsname{\reviewed{\ensuremath{>0.99}}}
\expandafter\def\csname GW230904_152545_MAXPASTRO\endcsname{\reviewed{0.75}}
\expandafter\def\csname GW230911_195324_MAXPASTRO\endcsname{\reviewed{\ensuremath{>0.99}}}
\expandafter\def\csname GW230914_111401_MAXPASTRO\endcsname{\reviewed{\ensuremath{>0.99}}}
\expandafter\def\csname GW230919_215712_MAXPASTRO\endcsname{\reviewed{\ensuremath{>0.99}}}
\expandafter\def\csname GW230920_064709_MAXPASTRO\endcsname{\reviewed{0.79}}
\expandafter\def\csname GW230920_071124_MAXPASTRO\endcsname{\reviewed{\ensuremath{>0.99}}}
\expandafter\def\csname GW230922_020344_MAXPASTRO\endcsname{\reviewed{\ensuremath{>0.99}}}
\expandafter\def\csname GW230922_040658_MAXPASTRO\endcsname{\reviewed{\ensuremath{>0.99}}}
\expandafter\def\csname GW230924_124453_MAXPASTRO\endcsname{\reviewed{\ensuremath{>0.99}}}
\expandafter\def\csname GW230925_143957_MAXPASTRO\endcsname{\reviewed{0.55}}
\expandafter\def\csname GW230927_043729_MAXPASTRO\endcsname{\reviewed{\ensuremath{>0.99}}}
\expandafter\def\csname GW230927_153832_MAXPASTRO\endcsname{\reviewed{\ensuremath{>0.99}}}
\expandafter\def\csname GW230928_215827_MAXPASTRO\endcsname{\reviewed{\ensuremath{>0.99}}}
\expandafter\def\csname GW230930_110730_MAXPASTRO\endcsname{\reviewed{\ensuremath{>0.99}}}
\expandafter\def\csname GW231001_140220_MAXPASTRO\endcsname{\reviewed{\ensuremath{>0.99}}}
\expandafter\def\csname GW231002_143916_MAXPASTRO\endcsname{\reviewed{0.90}}
\expandafter\def\csname GW231004_232346_MAXPASTRO\endcsname{\reviewed{0.97}}
\expandafter\def\csname GW231005_021030_MAXPASTRO\endcsname{\reviewed{\ensuremath{>0.99}}}
\expandafter\def\csname GW231005_091549_MAXPASTRO\endcsname{\reviewed{\ensuremath{>0.99}}}
\expandafter\def\csname GW231005_144455_MAXPASTRO\endcsname{\reviewed{0.52}}
\expandafter\def\csname GW231007_134720_MAXPASTRO\endcsname{\reviewed{0.63}}
\expandafter\def\csname GW231008_142521_MAXPASTRO\endcsname{\reviewed{\ensuremath{>0.99}}}
\expandafter\def\csname GW231013_135504_MAXPASTRO\endcsname{\reviewed{0.53}}
\expandafter\def\csname GW231014_040532_MAXPASTRO\endcsname{\reviewed{0.98}}
\expandafter\def\csname GW231018_233037_MAXPASTRO\endcsname{\reviewed{0.93}}
\expandafter\def\csname GW231020_142947_MAXPASTRO\endcsname{\reviewed{\ensuremath{>0.99}}}
\expandafter\def\csname GW231024_023603_MAXPASTRO\endcsname{\reviewed{0.51}}
\expandafter\def\csname GW231025_142306_MAXPASTRO\endcsname{\reviewed{0.71}}
\expandafter\def\csname GW231026_130704_MAXPASTRO\endcsname{\reviewed{0.95}}
\expandafter\def\csname GW231028_153006_MAXPASTRO\endcsname{\reviewed{\ensuremath{>0.99}}}
\expandafter\def\csname GW231029_111508_MAXPASTRO\endcsname{\reviewed{\ensuremath{>0.99}}}
\expandafter\def\csname GW231102_052214_MAXPASTRO\endcsname{\reviewed{0.72}}
\expandafter\def\csname GW231102_071736_MAXPASTRO\endcsname{\reviewed{\ensuremath{>0.99}}}
\expandafter\def\csname GW231102_232433_MAXPASTRO\endcsname{\reviewed{0.80}}
\expandafter\def\csname GW231104_133418_MAXPASTRO\endcsname{\reviewed{\ensuremath{>0.99}}}
\expandafter\def\csname GW231108_125142_MAXPASTRO\endcsname{\reviewed{\ensuremath{>0.99}}}
\expandafter\def\csname GW231110_040320_MAXPASTRO\endcsname{\reviewed{\ensuremath{>0.99}}}
\expandafter\def\csname GW231113_062050_MAXPASTRO\endcsname{\reviewed{0.71}}
\expandafter\def\csname GW231113_112825_MAXPASTRO\endcsname{\reviewed{0.51}}
\expandafter\def\csname GW231113_122623_MAXPASTRO\endcsname{\reviewed{\ensuremath{>0.99}}}
\expandafter\def\csname GW231113_150041_MAXPASTRO\endcsname{\reviewed{0.97}}
\expandafter\def\csname GW231113_200417_MAXPASTRO\endcsname{\reviewed{\ensuremath{>0.99}}}
\expandafter\def\csname GW231114_043211_MAXPASTRO\endcsname{\reviewed{\ensuremath{>0.99}}}
\expandafter\def\csname GW231118_005626_MAXPASTRO\endcsname{\reviewed{\ensuremath{>0.99}}}
\expandafter\def\csname GW231118_071402_MAXPASTRO\endcsname{\reviewed{\ensuremath{>0.99}}}
\expandafter\def\csname GW231118_090602_MAXPASTRO\endcsname{\reviewed{\ensuremath{>0.99}}}
\expandafter\def\csname GW231119_075248_MAXPASTRO\endcsname{\reviewed{\ensuremath{>0.99}}}
\expandafter\def\csname GW231120_022103_MAXPASTRO\endcsname{\reviewed{0.90}}
\expandafter\def\csname GW231123_135430_MAXPASTRO\endcsname{\reviewed{\ensuremath{>0.99}}}
\expandafter\def\csname GW231126_010928_MAXPASTRO\endcsname{\reviewed{0.86}}
\expandafter\def\csname GW231127_061546_MAXPASTRO\endcsname{\reviewed{0.55}}
\expandafter\def\csname GW231127_165300_MAXPASTRO\endcsname{\reviewed{\ensuremath{>0.99}}}
\expandafter\def\csname GW231129_081745_MAXPASTRO\endcsname{\reviewed{\ensuremath{>0.99}}}
\expandafter\def\csname GW231204_090648_MAXPASTRO\endcsname{\reviewed{0.78}}
\expandafter\def\csname GW231206_010629_MAXPASTRO\endcsname{\reviewed{0.58}}
\expandafter\def\csname GW231206_233134_MAXPASTRO\endcsname{\reviewed{\ensuremath{>0.99}}}
\expandafter\def\csname GW231206_233901_MAXPASTRO\endcsname{\reviewed{\ensuremath{>0.99}}}
\expandafter\def\csname GW231213_111417_MAXPASTRO\endcsname{\reviewed{\ensuremath{>0.99}}}
\expandafter\def\csname GW231220_173406_MAXPASTRO\endcsname{\reviewed{0.83}}
\expandafter\def\csname GW231221_135041_MAXPASTRO\endcsname{\reviewed{0.96}}
\expandafter\def\csname GW231223_032836_MAXPASTRO\endcsname{\reviewed{\ensuremath{>0.99}}}
\expandafter\def\csname GW231223_075055_MAXPASTRO\endcsname{\reviewed{0.98}}
\expandafter\def\csname GW231223_202619_MAXPASTRO\endcsname{\reviewed{\ensuremath{>0.99}}}
\expandafter\def\csname GW231224_024321_MAXPASTRO\endcsname{\reviewed{\ensuremath{>0.99}}}
\expandafter\def\csname GW231226_101520_MAXPASTRO\endcsname{\reviewed{\ensuremath{>0.99}}}
\expandafter\def\csname GW231230_170116_MAXPASTRO\endcsname{\reviewed{0.96}}
\expandafter\def\csname GW231231_120147_MAXPASTRO\endcsname{\reviewed{0.86}}
\expandafter\def\csname GW231231_154016_MAXPASTRO\endcsname{\reviewed{\ensuremath{>0.99}}}
\expandafter\def\csname GW240104_164932_MAXPASTRO\endcsname{\reviewed{\ensuremath{>0.99}}}
\expandafter\def\csname GW240105_151143_MAXPASTRO\endcsname{\reviewed{0.74}}
\expandafter\def\csname GW240107_013215_MAXPASTRO\endcsname{\reviewed{\ensuremath{>0.99}}}
\expandafter\def\csname GW240109_050431_MAXPASTRO\endcsname{\reviewed{\ensuremath{>0.99}}}

\expandafter\def\csname GW230517_044807_CWBPTERRES\endcsname{\reviewed{\text{--}}}
\expandafter\def\csname GW230518_125908_CWBPTERRES\endcsname{\reviewed{\text{--}}}
\expandafter\def\csname GW230528_145129_CWBPTERRES\endcsname{\reviewed{\text{--}}}
\expandafter\def\csname GW230529_181500_CWBPTERRES\endcsname{\reviewed{\text{--}}}
\expandafter\def\csname GW230531_141100_CWBPTERRES\endcsname{\reviewed{\text{--}}}
\expandafter\def\csname GW230601_224134_CWBPTERRES\endcsname{\reviewed{0.0001}}
\expandafter\def\csname GW230603_174756_CWBPTERRES\endcsname{\reviewed{\text{--}}}
\expandafter\def\csname GW230605_065343_CWBPTERRES\endcsname{\reviewed{0.9911}}
\expandafter\def\csname GW230606_004305_CWBPTERRES\endcsname{\reviewed{0.0016}}
\expandafter\def\csname GW230606_024545_CWBPTERRES\endcsname{\reviewed{\text{--}}}
\expandafter\def\csname GW230606_065320_CWBPTERRES\endcsname{\reviewed{\text{--}}}
\expandafter\def\csname GW230608_205047_CWBPTERRES\endcsname{\reviewed{0.0091}}
\expandafter\def\csname GW230609_010824_CWBPTERRES\endcsname{\reviewed{0.8353}}
\expandafter\def\csname GW230609_064958_CWBPTERRES\endcsname{\reviewed{0.0011}}
\expandafter\def\csname GW230610_061439_CWBPTERRES\endcsname{\reviewed{\text{--}}}
\expandafter\def\csname GW230615_160825_CWBPTERRES\endcsname{\reviewed{0.98}}
\expandafter\def\csname GW230618_102550_CWBPTERRES\endcsname{\reviewed{\text{--}}}
\expandafter\def\csname GW230624_113103_CWBPTERRES\endcsname{\reviewed{0.0012}}
\expandafter\def\csname GW230624_214944_CWBPTERRES\endcsname{\reviewed{\text{--}}}
\expandafter\def\csname GW230625_211655_CWBPTERRES\endcsname{\reviewed{\text{--}}}
\expandafter\def\csname GW230627_015337_CWBPTERRES\endcsname{\reviewed{0.0001}}
\expandafter\def\csname GW230628_231200_CWBPTERRES\endcsname{\reviewed{0.0}}
\expandafter\def\csname GW230630_070659_CWBPTERRES\endcsname{\reviewed{\text{--}}}
\expandafter\def\csname GW230630_125806_CWBPTERRES\endcsname{\reviewed{0.0324}}
\expandafter\def\csname GW230630_234532_CWBPTERRES\endcsname{\reviewed{\text{--}}}
\expandafter\def\csname GW230702_162025_CWBPTERRES\endcsname{\reviewed{\text{--}}}
\expandafter\def\csname GW230702_185453_CWBPTERRES\endcsname{\reviewed{0.0037}}
\expandafter\def\csname GW230704_021211_CWBPTERRES\endcsname{\reviewed{\text{--}}}
\expandafter\def\csname GW230704_212616_CWBPTERRES\endcsname{\reviewed{0.8578}}
\expandafter\def\csname GW230706_104333_CWBPTERRES\endcsname{\reviewed{\text{--}}}
\expandafter\def\csname GW230707_124047_CWBPTERRES\endcsname{\reviewed{0.0}}
\expandafter\def\csname GW230708_053705_CWBPTERRES\endcsname{\reviewed{\text{--}}}
\expandafter\def\csname GW230708_071859_CWBPTERRES\endcsname{\reviewed{0.4564}}
\expandafter\def\csname GW230708_230935_CWBPTERRES\endcsname{\reviewed{0.1958}}
\expandafter\def\csname GW230709_063445_CWBPTERRES\endcsname{\reviewed{0.9797}}
\expandafter\def\csname GW230709_122727_CWBPTERRES\endcsname{\reviewed{0.0057}}
\expandafter\def\csname GW230712_090405_CWBPTERRES\endcsname{\reviewed{0.0082}}
\expandafter\def\csname GW230717_102139_CWBPTERRES\endcsname{\reviewed{\text{--}}}
\expandafter\def\csname GW230721_222634_CWBPTERRES\endcsname{\reviewed{0.9793}}
\expandafter\def\csname GW230723_084820_CWBPTERRES\endcsname{\reviewed{0.355}}
\expandafter\def\csname GW230723_101834_CWBPTERRES\endcsname{\reviewed{\text{--}}}
\expandafter\def\csname GW230726_002940_CWBPTERRES\endcsname{\reviewed{\text{--}}}
\expandafter\def\csname GW230728_083628_CWBPTERRES\endcsname{\reviewed{\text{--}}}
\expandafter\def\csname GW230729_082317_CWBPTERRES\endcsname{\reviewed{\text{--}}}
\expandafter\def\csname GW230731_215307_CWBPTERRES\endcsname{\reviewed{\text{--}}}
\expandafter\def\csname GW230803_033412_CWBPTERRES\endcsname{\reviewed{0.32}}
\expandafter\def\csname GW230805_034249_CWBPTERRES\endcsname{\reviewed{0.5058}}
\expandafter\def\csname GW230806_204041_CWBPTERRES\endcsname{\reviewed{0.0037}}
\expandafter\def\csname GW230807_205045_CWBPTERRES\endcsname{\reviewed{0.8037}}
\expandafter\def\csname GW230811_032116_CWBPTERRES\endcsname{\reviewed{0.0009}}
\expandafter\def\csname GW230814_061920_CWBPTERRES\endcsname{\reviewed{0.0014}}
\expandafter\def\csname GW230814_230901_CWBPTERRES\endcsname{\reviewed{\text{--}}}
\expandafter\def\csname GW230817_212349_CWBPTERRES\endcsname{\reviewed{\text{--}}}
\expandafter\def\csname GW230819_171910_CWBPTERRES\endcsname{\reviewed{0.0014}}
\expandafter\def\csname GW230820_212515_CWBPTERRES\endcsname{\reviewed{0.8955}}
\expandafter\def\csname GW230822_230337_CWBPTERRES\endcsname{\reviewed{0.931}}
\expandafter\def\csname GW230823_142524_CWBPTERRES\endcsname{\reviewed{\text{--}}}
\expandafter\def\csname GW230824_033047_CWBPTERRES\endcsname{\reviewed{0.0007}}
\expandafter\def\csname GW230824_135331_CWBPTERRES\endcsname{\reviewed{0.4172}}
\expandafter\def\csname GW230825_041334_CWBPTERRES\endcsname{\reviewed{0.1655}}
\expandafter\def\csname GW230830_064744_CWBPTERRES\endcsname{\reviewed{\text{--}}}
\expandafter\def\csname GW230831_015414_CWBPTERRES\endcsname{\reviewed{0.7967}}
\expandafter\def\csname GW230831_134621_CWBPTERRES\endcsname{\reviewed{\text{--}}}
\expandafter\def\csname GW230902_122814_CWBPTERRES\endcsname{\reviewed{0.9699}}
\expandafter\def\csname GW230902_150325_CWBPTERRES\endcsname{\reviewed{\text{--}}}
\expandafter\def\csname GW230902_172430_CWBPTERRES\endcsname{\reviewed{\text{--}}}
\expandafter\def\csname GW230902_224555_CWBPTERRES\endcsname{\reviewed{\text{--}}}
\expandafter\def\csname GW230904_051013_CWBPTERRES\endcsname{\reviewed{\text{--}}}
\expandafter\def\csname GW230904_152545_CWBPTERRES\endcsname{\reviewed{\text{--}}}
\expandafter\def\csname GW230911_195324_CWBPTERRES\endcsname{\reviewed{\text{--}}}
\expandafter\def\csname GW230914_111401_CWBPTERRES\endcsname{\reviewed{0.0}}
\expandafter\def\csname GW230919_215712_CWBPTERRES\endcsname{\reviewed{0.0}}
\expandafter\def\csname GW230920_064709_CWBPTERRES\endcsname{\reviewed{\text{--}}}
\expandafter\def\csname GW230920_071124_CWBPTERRES\endcsname{\reviewed{0.0}}
\expandafter\def\csname GW230922_020344_CWBPTERRES\endcsname{\reviewed{0.0017}}
\expandafter\def\csname GW230922_040658_CWBPTERRES\endcsname{\reviewed{0.0}}
\expandafter\def\csname GW230924_124453_CWBPTERRES\endcsname{\reviewed{0.0}}
\expandafter\def\csname GW230925_143957_CWBPTERRES\endcsname{\reviewed{0.8}}
\expandafter\def\csname GW230927_043729_CWBPTERRES\endcsname{\reviewed{0.0}}
\expandafter\def\csname GW230927_153832_CWBPTERRES\endcsname{\reviewed{0.0001}}
\expandafter\def\csname GW230928_215827_CWBPTERRES\endcsname{\reviewed{0.0011}}
\expandafter\def\csname GW230930_110730_CWBPTERRES\endcsname{\reviewed{0.4172}}
\expandafter\def\csname GW231001_140220_CWBPTERRES\endcsname{\reviewed{0.0}}
\expandafter\def\csname GW231002_143916_CWBPTERRES\endcsname{\reviewed{\text{--}}}
\expandafter\def\csname GW231004_232346_CWBPTERRES\endcsname{\reviewed{0.0326}}
\expandafter\def\csname GW231005_021030_CWBPTERRES\endcsname{\reviewed{0.0015}}
\expandafter\def\csname GW231005_091549_CWBPTERRES\endcsname{\reviewed{0.866}}
\expandafter\def\csname GW231005_144455_CWBPTERRES\endcsname{\reviewed{\text{--}}}
\expandafter\def\csname GW231007_134720_CWBPTERRES\endcsname{\reviewed{\text{--}}}
\expandafter\def\csname GW231008_142521_CWBPTERRES\endcsname{\reviewed{\text{--}}}
\expandafter\def\csname GW231013_135504_CWBPTERRES\endcsname{\reviewed{\text{--}}}
\expandafter\def\csname GW231014_040532_CWBPTERRES\endcsname{\reviewed{0.7651}}
\expandafter\def\csname GW231018_233037_CWBPTERRES\endcsname{\reviewed{\text{--}}}
\expandafter\def\csname GW231020_142947_CWBPTERRES\endcsname{\reviewed{\text{--}}}
\expandafter\def\csname GW231024_023603_CWBPTERRES\endcsname{\reviewed{\text{--}}}
\expandafter\def\csname GW231025_142306_CWBPTERRES\endcsname{\reviewed{0.9863}}
\expandafter\def\csname GW231026_130704_CWBPTERRES\endcsname{\reviewed{\text{--}}}
\expandafter\def\csname GW231028_153006_CWBPTERRES\endcsname{\reviewed{0.0}}
\expandafter\def\csname GW231029_111508_CWBPTERRES\endcsname{\reviewed{\text{--}}}
\expandafter\def\csname GW231102_052214_CWBPTERRES\endcsname{\reviewed{0.8895}}
\expandafter\def\csname GW231102_071736_CWBPTERRES\endcsname{\reviewed{0.0}}
\expandafter\def\csname GW231102_232433_CWBPTERRES\endcsname{\reviewed{\text{--}}}
\expandafter\def\csname GW231104_133418_CWBPTERRES\endcsname{\reviewed{\text{--}}}
\expandafter\def\csname GW231108_125142_CWBPTERRES\endcsname{\reviewed{0.0}}
\expandafter\def\csname GW231110_040320_CWBPTERRES\endcsname{\reviewed{\text{--}}}
\expandafter\def\csname GW231113_062050_CWBPTERRES\endcsname{\reviewed{\text{--}}}
\expandafter\def\csname GW231113_112825_CWBPTERRES\endcsname{\reviewed{\text{--}}}
\expandafter\def\csname GW231113_122623_CWBPTERRES\endcsname{\reviewed{\text{--}}}
\expandafter\def\csname GW231113_150041_CWBPTERRES\endcsname{\reviewed{0.1874}}
\expandafter\def\csname GW231113_200417_CWBPTERRES\endcsname{\reviewed{\text{--}}}
\expandafter\def\csname GW231114_043211_CWBPTERRES\endcsname{\reviewed{\text{--}}}
\expandafter\def\csname GW231118_005626_CWBPTERRES\endcsname{\reviewed{\text{--}}}
\expandafter\def\csname GW231118_071402_CWBPTERRES\endcsname{\reviewed{0.0079}}
\expandafter\def\csname GW231118_090602_CWBPTERRES\endcsname{\reviewed{\text{--}}}
\expandafter\def\csname GW231119_075248_CWBPTERRES\endcsname{\reviewed{0.6977}}
\expandafter\def\csname GW231120_022103_CWBPTERRES\endcsname{\reviewed{\text{--}}}
\expandafter\def\csname GW231123_135430_CWBPTERRES\endcsname{\reviewed{0.0002}}
\expandafter\def\csname GW231126_010928_CWBPTERRES\endcsname{\reviewed{0.3317}}
\expandafter\def\csname GW231127_061546_CWBPTERRES\endcsname{\reviewed{\text{--}}}
\expandafter\def\csname GW231127_165300_CWBPTERRES\endcsname{\reviewed{0.0004}}
\expandafter\def\csname GW231129_081745_CWBPTERRES\endcsname{\reviewed{0.0069}}
\expandafter\def\csname GW231204_090648_CWBPTERRES\endcsname{\reviewed{\text{--}}}
\expandafter\def\csname GW231206_010629_CWBPTERRES\endcsname{\reviewed{0.5442}}
\expandafter\def\csname GW231206_233134_CWBPTERRES\endcsname{\reviewed{0.0}}
\expandafter\def\csname GW231206_233901_CWBPTERRES\endcsname{\reviewed{0.0}}
\expandafter\def\csname GW231213_111417_CWBPTERRES\endcsname{\reviewed{0.0007}}
\expandafter\def\csname GW231220_173406_CWBPTERRES\endcsname{\reviewed{0.841}}
\expandafter\def\csname GW231221_135041_CWBPTERRES\endcsname{\reviewed{0.0383}}
\expandafter\def\csname GW231223_032836_CWBPTERRES\endcsname{\reviewed{0.0007}}
\expandafter\def\csname GW231223_075055_CWBPTERRES\endcsname{\reviewed{\text{--}}}
\expandafter\def\csname GW231223_202619_CWBPTERRES\endcsname{\reviewed{\text{--}}}
\expandafter\def\csname GW231224_024321_CWBPTERRES\endcsname{\reviewed{\text{--}}}
\expandafter\def\csname GW231226_101520_CWBPTERRES\endcsname{\reviewed{0.0001}}
\expandafter\def\csname GW231230_170116_CWBPTERRES\endcsname{\reviewed{0.0351}}
\expandafter\def\csname GW231231_120147_CWBPTERRES\endcsname{\reviewed{0.3862}}
\expandafter\def\csname GW231231_154016_CWBPTERRES\endcsname{\reviewed{\text{--}}}
\expandafter\def\csname GW240104_164932_CWBPTERRES\endcsname{\reviewed{\text{--}}}
\expandafter\def\csname GW240105_151143_CWBPTERRES\endcsname{\reviewed{\text{--}}}
\expandafter\def\csname GW240107_013215_CWBPTERRES\endcsname{\reviewed{0.0455}}
\expandafter\def\csname GW240109_050431_CWBPTERRES\endcsname{\reviewed{\text{--}}}

\expandafter\def\csname GW230517_044807_CWBPASTRO\endcsname{\reviewed{\text{--}}}
\expandafter\def\csname GW230518_125908_CWBPASTRO\endcsname{\reviewed{\text{--}}}
\expandafter\def\csname GW230528_145129_CWBPASTRO\endcsname{\reviewed{\text{--}}}
\expandafter\def\csname GW230529_181500_CWBPASTRO\endcsname{\reviewed{\text{--}}}
\expandafter\def\csname GW230531_141100_CWBPASTRO\endcsname{\reviewed{\text{--}}}
\expandafter\def\csname GW230601_224134_CWBPASTRO\endcsname{\reviewed{\ensuremath{>0.99}}}
\expandafter\def\csname GW230603_174756_CWBPASTRO\endcsname{\reviewed{\text{--}}}
\expandafter\def\csname GW230605_065343_CWBPASTRO\endcsname{\reviewed{\ensuremath{<0.01}}}
\expandafter\def\csname GW230606_004305_CWBPASTRO\endcsname{\reviewed{\ensuremath{>0.99}}}
\expandafter\def\csname GW230606_024545_CWBPASTRO\endcsname{\reviewed{\text{--}}}
\expandafter\def\csname GW230606_065320_CWBPASTRO\endcsname{\reviewed{\text{--}}}
\expandafter\def\csname GW230608_205047_CWBPASTRO\endcsname{\reviewed{\ensuremath{>0.99}}}
\expandafter\def\csname GW230609_010824_CWBPASTRO\endcsname{\reviewed{0.16}}
\expandafter\def\csname GW230609_064958_CWBPASTRO\endcsname{\reviewed{\ensuremath{>0.99}}}
\expandafter\def\csname GW230610_061439_CWBPASTRO\endcsname{\reviewed{\text{--}}}
\expandafter\def\csname GW230615_160825_CWBPASTRO\endcsname{\reviewed{0.02}}
\expandafter\def\csname GW230618_102550_CWBPASTRO\endcsname{\reviewed{\text{--}}}
\expandafter\def\csname GW230624_113103_CWBPASTRO\endcsname{\reviewed{\ensuremath{>0.99}}}
\expandafter\def\csname GW230624_214944_CWBPASTRO\endcsname{\reviewed{\text{--}}}
\expandafter\def\csname GW230625_211655_CWBPASTRO\endcsname{\reviewed{\text{--}}}
\expandafter\def\csname GW230627_015337_CWBPASTRO\endcsname{\reviewed{\ensuremath{>0.99}}}
\expandafter\def\csname GW230628_231200_CWBPASTRO\endcsname{\reviewed{\ensuremath{>0.99}}}
\expandafter\def\csname GW230630_070659_CWBPASTRO\endcsname{\reviewed{\text{--}}}
\expandafter\def\csname GW230630_125806_CWBPASTRO\endcsname{\reviewed{0.97}}
\expandafter\def\csname GW230630_234532_CWBPASTRO\endcsname{\reviewed{\text{--}}}
\expandafter\def\csname GW230702_162025_CWBPASTRO\endcsname{\reviewed{\text{--}}}
\expandafter\def\csname GW230702_185453_CWBPASTRO\endcsname{\reviewed{\ensuremath{>0.99}}}
\expandafter\def\csname GW230704_021211_CWBPASTRO\endcsname{\reviewed{\text{--}}}
\expandafter\def\csname GW230704_212616_CWBPASTRO\endcsname{\reviewed{0.14}}
\expandafter\def\csname GW230706_104333_CWBPASTRO\endcsname{\reviewed{\text{--}}}
\expandafter\def\csname GW230707_124047_CWBPASTRO\endcsname{\reviewed{\ensuremath{>0.99}}}
\expandafter\def\csname GW230708_053705_CWBPASTRO\endcsname{\reviewed{\text{--}}}
\expandafter\def\csname GW230708_071859_CWBPASTRO\endcsname{\reviewed{0.54}}
\expandafter\def\csname GW230708_230935_CWBPASTRO\endcsname{\reviewed{0.80}}
\expandafter\def\csname GW230709_063445_CWBPASTRO\endcsname{\reviewed{0.02}}
\expandafter\def\csname GW230709_122727_CWBPASTRO\endcsname{\reviewed{\ensuremath{>0.99}}}
\expandafter\def\csname GW230712_090405_CWBPASTRO\endcsname{\reviewed{\ensuremath{>0.99}}}
\expandafter\def\csname GW230717_102139_CWBPASTRO\endcsname{\reviewed{\text{--}}}
\expandafter\def\csname GW230721_222634_CWBPASTRO\endcsname{\reviewed{0.02}}
\expandafter\def\csname GW230723_084820_CWBPASTRO\endcsname{\reviewed{0.65}}
\expandafter\def\csname GW230723_101834_CWBPASTRO\endcsname{\reviewed{\text{--}}}
\expandafter\def\csname GW230726_002940_CWBPASTRO\endcsname{\reviewed{\text{--}}}
\expandafter\def\csname GW230728_083628_CWBPASTRO\endcsname{\reviewed{\text{--}}}
\expandafter\def\csname GW230729_082317_CWBPASTRO\endcsname{\reviewed{\text{--}}}
\expandafter\def\csname GW230731_215307_CWBPASTRO\endcsname{\reviewed{\text{--}}}
\expandafter\def\csname GW230803_033412_CWBPASTRO\endcsname{\reviewed{0.68}}
\expandafter\def\csname GW230805_034249_CWBPASTRO\endcsname{\reviewed{0.49}}
\expandafter\def\csname GW230806_204041_CWBPASTRO\endcsname{\reviewed{\ensuremath{>0.99}}}
\expandafter\def\csname GW230807_205045_CWBPASTRO\endcsname{\reviewed{0.20}}
\expandafter\def\csname GW230811_032116_CWBPASTRO\endcsname{\reviewed{\ensuremath{>0.99}}}
\expandafter\def\csname GW230814_061920_CWBPASTRO\endcsname{\reviewed{\ensuremath{>0.99}}}
\expandafter\def\csname GW230814_230901_CWBPASTRO\endcsname{\reviewed{\text{--}}}
\expandafter\def\csname GW230817_212349_CWBPASTRO\endcsname{\reviewed{\text{--}}}
\expandafter\def\csname GW230819_171910_CWBPASTRO\endcsname{\reviewed{\ensuremath{>0.99}}}
\expandafter\def\csname GW230820_212515_CWBPASTRO\endcsname{\reviewed{0.10}}
\expandafter\def\csname GW230822_230337_CWBPASTRO\endcsname{\reviewed{0.07}}
\expandafter\def\csname GW230823_142524_CWBPASTRO\endcsname{\reviewed{\text{--}}}
\expandafter\def\csname GW230824_033047_CWBPASTRO\endcsname{\reviewed{\ensuremath{>0.99}}}
\expandafter\def\csname GW230824_135331_CWBPASTRO\endcsname{\reviewed{0.58}}
\expandafter\def\csname GW230825_041334_CWBPASTRO\endcsname{\reviewed{0.83}}
\expandafter\def\csname GW230830_064744_CWBPASTRO\endcsname{\reviewed{\text{--}}}
\expandafter\def\csname GW230831_015414_CWBPASTRO\endcsname{\reviewed{0.20}}
\expandafter\def\csname GW230831_134621_CWBPASTRO\endcsname{\reviewed{\text{--}}}
\expandafter\def\csname GW230902_122814_CWBPASTRO\endcsname{\reviewed{0.03}}
\expandafter\def\csname GW230902_150325_CWBPASTRO\endcsname{\reviewed{\text{--}}}
\expandafter\def\csname GW230902_172430_CWBPASTRO\endcsname{\reviewed{\text{--}}}
\expandafter\def\csname GW230902_224555_CWBPASTRO\endcsname{\reviewed{\text{--}}}
\expandafter\def\csname GW230904_051013_CWBPASTRO\endcsname{\reviewed{\text{--}}}
\expandafter\def\csname GW230904_152545_CWBPASTRO\endcsname{\reviewed{\text{--}}}
\expandafter\def\csname GW230911_195324_CWBPASTRO\endcsname{\reviewed{\text{--}}}
\expandafter\def\csname GW230914_111401_CWBPASTRO\endcsname{\reviewed{\ensuremath{>0.99}}}
\expandafter\def\csname GW230919_215712_CWBPASTRO\endcsname{\reviewed{\ensuremath{>0.99}}}
\expandafter\def\csname GW230920_064709_CWBPASTRO\endcsname{\reviewed{\text{--}}}
\expandafter\def\csname GW230920_071124_CWBPASTRO\endcsname{\reviewed{\ensuremath{>0.99}}}
\expandafter\def\csname GW230922_020344_CWBPASTRO\endcsname{\reviewed{\ensuremath{>0.99}}}
\expandafter\def\csname GW230922_040658_CWBPASTRO\endcsname{\reviewed{\ensuremath{>0.99}}}
\expandafter\def\csname GW230924_124453_CWBPASTRO\endcsname{\reviewed{\ensuremath{>0.99}}}
\expandafter\def\csname GW230925_143957_CWBPASTRO\endcsname{\reviewed{0.20}}
\expandafter\def\csname GW230927_043729_CWBPASTRO\endcsname{\reviewed{\ensuremath{>0.99}}}
\expandafter\def\csname GW230927_153832_CWBPASTRO\endcsname{\reviewed{\ensuremath{>0.99}}}
\expandafter\def\csname GW230928_215827_CWBPASTRO\endcsname{\reviewed{\ensuremath{>0.99}}}
\expandafter\def\csname GW230930_110730_CWBPASTRO\endcsname{\reviewed{0.58}}
\expandafter\def\csname GW231001_140220_CWBPASTRO\endcsname{\reviewed{\ensuremath{>0.99}}}
\expandafter\def\csname GW231002_143916_CWBPASTRO\endcsname{\reviewed{\text{--}}}
\expandafter\def\csname GW231004_232346_CWBPASTRO\endcsname{\reviewed{0.97}}
\expandafter\def\csname GW231005_021030_CWBPASTRO\endcsname{\reviewed{\ensuremath{>0.99}}}
\expandafter\def\csname GW231005_091549_CWBPASTRO\endcsname{\reviewed{0.13}}
\expandafter\def\csname GW231005_144455_CWBPASTRO\endcsname{\reviewed{\text{--}}}
\expandafter\def\csname GW231007_134720_CWBPASTRO\endcsname{\reviewed{\text{--}}}
\expandafter\def\csname GW231008_142521_CWBPASTRO\endcsname{\reviewed{\text{--}}}
\expandafter\def\csname GW231013_135504_CWBPASTRO\endcsname{\reviewed{\text{--}}}
\expandafter\def\csname GW231014_040532_CWBPASTRO\endcsname{\reviewed{0.23}}
\expandafter\def\csname GW231018_233037_CWBPASTRO\endcsname{\reviewed{\text{--}}}
\expandafter\def\csname GW231020_142947_CWBPASTRO\endcsname{\reviewed{\text{--}}}
\expandafter\def\csname GW231024_023603_CWBPASTRO\endcsname{\reviewed{\text{--}}}
\expandafter\def\csname GW231025_142306_CWBPASTRO\endcsname{\reviewed{0.01}}
\expandafter\def\csname GW231026_130704_CWBPASTRO\endcsname{\reviewed{\text{--}}}
\expandafter\def\csname GW231028_153006_CWBPASTRO\endcsname{\reviewed{\ensuremath{>0.99}}}
\expandafter\def\csname GW231029_111508_CWBPASTRO\endcsname{\reviewed{\text{--}}}
\expandafter\def\csname GW231102_052214_CWBPASTRO\endcsname{\reviewed{0.11}}
\expandafter\def\csname GW231102_071736_CWBPASTRO\endcsname{\reviewed{\ensuremath{>0.99}}}
\expandafter\def\csname GW231102_232433_CWBPASTRO\endcsname{\reviewed{\text{--}}}
\expandafter\def\csname GW231104_133418_CWBPASTRO\endcsname{\reviewed{\text{--}}}
\expandafter\def\csname GW231108_125142_CWBPASTRO\endcsname{\reviewed{\ensuremath{>0.99}}}
\expandafter\def\csname GW231110_040320_CWBPASTRO\endcsname{\reviewed{\text{--}}}
\expandafter\def\csname GW231113_062050_CWBPASTRO\endcsname{\reviewed{\text{--}}}
\expandafter\def\csname GW231113_112825_CWBPASTRO\endcsname{\reviewed{\text{--}}}
\expandafter\def\csname GW231113_122623_CWBPASTRO\endcsname{\reviewed{\text{--}}}
\expandafter\def\csname GW231113_150041_CWBPASTRO\endcsname{\reviewed{0.81}}
\expandafter\def\csname GW231113_200417_CWBPASTRO\endcsname{\reviewed{\text{--}}}
\expandafter\def\csname GW231114_043211_CWBPASTRO\endcsname{\reviewed{\text{--}}}
\expandafter\def\csname GW231118_005626_CWBPASTRO\endcsname{\reviewed{\text{--}}}
\expandafter\def\csname GW231118_071402_CWBPASTRO\endcsname{\reviewed{\ensuremath{>0.99}}}
\expandafter\def\csname GW231118_090602_CWBPASTRO\endcsname{\reviewed{\text{--}}}
\expandafter\def\csname GW231119_075248_CWBPASTRO\endcsname{\reviewed{0.30}}
\expandafter\def\csname GW231120_022103_CWBPASTRO\endcsname{\reviewed{\text{--}}}
\expandafter\def\csname GW231123_135430_CWBPASTRO\endcsname{\reviewed{\ensuremath{>0.99}}}
\expandafter\def\csname GW231126_010928_CWBPASTRO\endcsname{\reviewed{0.67}}
\expandafter\def\csname GW231127_061546_CWBPASTRO\endcsname{\reviewed{\text{--}}}
\expandafter\def\csname GW231127_165300_CWBPASTRO\endcsname{\reviewed{\ensuremath{>0.99}}}
\expandafter\def\csname GW231129_081745_CWBPASTRO\endcsname{\reviewed{\ensuremath{>0.99}}}
\expandafter\def\csname GW231204_090648_CWBPASTRO\endcsname{\reviewed{\text{--}}}
\expandafter\def\csname GW231206_010629_CWBPASTRO\endcsname{\reviewed{0.46}}
\expandafter\def\csname GW231206_233134_CWBPASTRO\endcsname{\reviewed{\ensuremath{>0.99}}}
\expandafter\def\csname GW231206_233901_CWBPASTRO\endcsname{\reviewed{\ensuremath{>0.99}}}
\expandafter\def\csname GW231213_111417_CWBPASTRO\endcsname{\reviewed{\ensuremath{>0.99}}}
\expandafter\def\csname GW231220_173406_CWBPASTRO\endcsname{\reviewed{0.16}}
\expandafter\def\csname GW231221_135041_CWBPASTRO\endcsname{\reviewed{0.96}}
\expandafter\def\csname GW231223_032836_CWBPASTRO\endcsname{\reviewed{\ensuremath{>0.99}}}
\expandafter\def\csname GW231223_075055_CWBPASTRO\endcsname{\reviewed{\text{--}}}
\expandafter\def\csname GW231223_202619_CWBPASTRO\endcsname{\reviewed{\text{--}}}
\expandafter\def\csname GW231224_024321_CWBPASTRO\endcsname{\reviewed{\text{--}}}
\expandafter\def\csname GW231226_101520_CWBPASTRO\endcsname{\reviewed{\ensuremath{>0.99}}}
\expandafter\def\csname GW231230_170116_CWBPASTRO\endcsname{\reviewed{0.96}}
\expandafter\def\csname GW231231_120147_CWBPASTRO\endcsname{\reviewed{0.61}}
\expandafter\def\csname GW231231_154016_CWBPASTRO\endcsname{\reviewed{\text{--}}}
\expandafter\def\csname GW240104_164932_CWBPASTRO\endcsname{\reviewed{\text{--}}}
\expandafter\def\csname GW240105_151143_CWBPASTRO\endcsname{\reviewed{\text{--}}}
\expandafter\def\csname GW240107_013215_CWBPASTRO\endcsname{\reviewed{0.95}}
\expandafter\def\csname GW240109_050431_CWBPASTRO\endcsname{\reviewed{\text{--}}}

\expandafter\def\csname GW230517_044807_CWBMEETSPASTROTHRESH\endcsname{\reviewed{}}
\expandafter\def\csname GW230518_125908_CWBMEETSPASTROTHRESH\endcsname{\reviewed{}}
\expandafter\def\csname GW230528_145129_CWBMEETSPASTROTHRESH\endcsname{\reviewed{}}
\expandafter\def\csname GW230529_181500_CWBMEETSPASTROTHRESH\endcsname{\reviewed{}}
\expandafter\def\csname GW230531_141100_CWBMEETSPASTROTHRESH\endcsname{\reviewed{}}
\expandafter\def\csname GW230601_224134_CWBMEETSPASTROTHRESH\endcsname{\reviewed{}}
\expandafter\def\csname GW230603_174756_CWBMEETSPASTROTHRESH\endcsname{\reviewed{}}
\expandafter\def\csname GW230605_065343_CWBMEETSPASTROTHRESH\endcsname{\reviewed{\it }}
\expandafter\def\csname GW230606_004305_CWBMEETSPASTROTHRESH\endcsname{\reviewed{}}
\expandafter\def\csname GW230606_024545_CWBMEETSPASTROTHRESH\endcsname{\reviewed{}}
\expandafter\def\csname GW230606_065320_CWBMEETSPASTROTHRESH\endcsname{\reviewed{}}
\expandafter\def\csname GW230608_205047_CWBMEETSPASTROTHRESH\endcsname{\reviewed{}}
\expandafter\def\csname GW230609_010824_CWBMEETSPASTROTHRESH\endcsname{\reviewed{\it }}
\expandafter\def\csname GW230609_064958_CWBMEETSPASTROTHRESH\endcsname{\reviewed{}}
\expandafter\def\csname GW230610_061439_CWBMEETSPASTROTHRESH\endcsname{\reviewed{}}
\expandafter\def\csname GW230615_160825_CWBMEETSPASTROTHRESH\endcsname{\reviewed{\it }}
\expandafter\def\csname GW230618_102550_CWBMEETSPASTROTHRESH\endcsname{\reviewed{}}
\expandafter\def\csname GW230624_113103_CWBMEETSPASTROTHRESH\endcsname{\reviewed{}}
\expandafter\def\csname GW230624_214944_CWBMEETSPASTROTHRESH\endcsname{\reviewed{}}
\expandafter\def\csname GW230625_211655_CWBMEETSPASTROTHRESH\endcsname{\reviewed{}}
\expandafter\def\csname GW230627_015337_CWBMEETSPASTROTHRESH\endcsname{\reviewed{}}
\expandafter\def\csname GW230628_231200_CWBMEETSPASTROTHRESH\endcsname{\reviewed{}}
\expandafter\def\csname GW230630_070659_CWBMEETSPASTROTHRESH\endcsname{\reviewed{}}
\expandafter\def\csname GW230630_125806_CWBMEETSPASTROTHRESH\endcsname{\reviewed{}}
\expandafter\def\csname GW230630_234532_CWBMEETSPASTROTHRESH\endcsname{\reviewed{}}
\expandafter\def\csname GW230702_162025_CWBMEETSPASTROTHRESH\endcsname{\reviewed{}}
\expandafter\def\csname GW230702_185453_CWBMEETSPASTROTHRESH\endcsname{\reviewed{}}
\expandafter\def\csname GW230704_021211_CWBMEETSPASTROTHRESH\endcsname{\reviewed{}}
\expandafter\def\csname GW230704_212616_CWBMEETSPASTROTHRESH\endcsname{\reviewed{\it }}
\expandafter\def\csname GW230706_104333_CWBMEETSPASTROTHRESH\endcsname{\reviewed{}}
\expandafter\def\csname GW230707_124047_CWBMEETSPASTROTHRESH\endcsname{\reviewed{}}
\expandafter\def\csname GW230708_053705_CWBMEETSPASTROTHRESH\endcsname{\reviewed{}}
\expandafter\def\csname GW230708_071859_CWBMEETSPASTROTHRESH\endcsname{\reviewed{}}
\expandafter\def\csname GW230708_230935_CWBMEETSPASTROTHRESH\endcsname{\reviewed{}}
\expandafter\def\csname GW230709_063445_CWBMEETSPASTROTHRESH\endcsname{\reviewed{\it }}
\expandafter\def\csname GW230709_122727_CWBMEETSPASTROTHRESH\endcsname{\reviewed{}}
\expandafter\def\csname GW230712_090405_CWBMEETSPASTROTHRESH\endcsname{\reviewed{}}
\expandafter\def\csname GW230717_102139_CWBMEETSPASTROTHRESH\endcsname{\reviewed{}}
\expandafter\def\csname GW230721_222634_CWBMEETSPASTROTHRESH\endcsname{\reviewed{\it }}
\expandafter\def\csname GW230723_084820_CWBMEETSPASTROTHRESH\endcsname{\reviewed{}}
\expandafter\def\csname GW230723_101834_CWBMEETSPASTROTHRESH\endcsname{\reviewed{}}
\expandafter\def\csname GW230726_002940_CWBMEETSPASTROTHRESH\endcsname{\reviewed{}}
\expandafter\def\csname GW230728_083628_CWBMEETSPASTROTHRESH\endcsname{\reviewed{}}
\expandafter\def\csname GW230729_082317_CWBMEETSPASTROTHRESH\endcsname{\reviewed{}}
\expandafter\def\csname GW230731_215307_CWBMEETSPASTROTHRESH\endcsname{\reviewed{}}
\expandafter\def\csname GW230803_033412_CWBMEETSPASTROTHRESH\endcsname{\reviewed{}}
\expandafter\def\csname GW230805_034249_CWBMEETSPASTROTHRESH\endcsname{\reviewed{\it }}
\expandafter\def\csname GW230806_204041_CWBMEETSPASTROTHRESH\endcsname{\reviewed{}}
\expandafter\def\csname GW230807_205045_CWBMEETSPASTROTHRESH\endcsname{\reviewed{\it }}
\expandafter\def\csname GW230811_032116_CWBMEETSPASTROTHRESH\endcsname{\reviewed{}}
\expandafter\def\csname GW230814_061920_CWBMEETSPASTROTHRESH\endcsname{\reviewed{}}
\expandafter\def\csname GW230814_230901_CWBMEETSPASTROTHRESH\endcsname{\reviewed{}}
\expandafter\def\csname GW230817_212349_CWBMEETSPASTROTHRESH\endcsname{\reviewed{}}
\expandafter\def\csname GW230819_171910_CWBMEETSPASTROTHRESH\endcsname{\reviewed{}}
\expandafter\def\csname GW230820_212515_CWBMEETSPASTROTHRESH\endcsname{\reviewed{\it }}
\expandafter\def\csname GW230822_230337_CWBMEETSPASTROTHRESH\endcsname{\reviewed{\it }}
\expandafter\def\csname GW230823_142524_CWBMEETSPASTROTHRESH\endcsname{\reviewed{}}
\expandafter\def\csname GW230824_033047_CWBMEETSPASTROTHRESH\endcsname{\reviewed{}}
\expandafter\def\csname GW230824_135331_CWBMEETSPASTROTHRESH\endcsname{\reviewed{}}
\expandafter\def\csname GW230825_041334_CWBMEETSPASTROTHRESH\endcsname{\reviewed{}}
\expandafter\def\csname GW230830_064744_CWBMEETSPASTROTHRESH\endcsname{\reviewed{}}
\expandafter\def\csname GW230831_015414_CWBMEETSPASTROTHRESH\endcsname{\reviewed{\it }}
\expandafter\def\csname GW230831_134621_CWBMEETSPASTROTHRESH\endcsname{\reviewed{}}
\expandafter\def\csname GW230902_122814_CWBMEETSPASTROTHRESH\endcsname{\reviewed{\it }}
\expandafter\def\csname GW230902_150325_CWBMEETSPASTROTHRESH\endcsname{\reviewed{}}
\expandafter\def\csname GW230902_172430_CWBMEETSPASTROTHRESH\endcsname{\reviewed{}}
\expandafter\def\csname GW230902_224555_CWBMEETSPASTROTHRESH\endcsname{\reviewed{}}
\expandafter\def\csname GW230904_051013_CWBMEETSPASTROTHRESH\endcsname{\reviewed{}}
\expandafter\def\csname GW230904_152545_CWBMEETSPASTROTHRESH\endcsname{\reviewed{}}
\expandafter\def\csname GW230911_195324_CWBMEETSPASTROTHRESH\endcsname{\reviewed{}}
\expandafter\def\csname GW230914_111401_CWBMEETSPASTROTHRESH\endcsname{\reviewed{}}
\expandafter\def\csname GW230919_215712_CWBMEETSPASTROTHRESH\endcsname{\reviewed{}}
\expandafter\def\csname GW230920_064709_CWBMEETSPASTROTHRESH\endcsname{\reviewed{}}
\expandafter\def\csname GW230920_071124_CWBMEETSPASTROTHRESH\endcsname{\reviewed{}}
\expandafter\def\csname GW230922_020344_CWBMEETSPASTROTHRESH\endcsname{\reviewed{}}
\expandafter\def\csname GW230922_040658_CWBMEETSPASTROTHRESH\endcsname{\reviewed{}}
\expandafter\def\csname GW230924_124453_CWBMEETSPASTROTHRESH\endcsname{\reviewed{}}
\expandafter\def\csname GW230925_143957_CWBMEETSPASTROTHRESH\endcsname{\reviewed{\it }}
\expandafter\def\csname GW230927_043729_CWBMEETSPASTROTHRESH\endcsname{\reviewed{}}
\expandafter\def\csname GW230927_153832_CWBMEETSPASTROTHRESH\endcsname{\reviewed{}}
\expandafter\def\csname GW230928_215827_CWBMEETSPASTROTHRESH\endcsname{\reviewed{}}
\expandafter\def\csname GW230930_110730_CWBMEETSPASTROTHRESH\endcsname{\reviewed{}}
\expandafter\def\csname GW231001_140220_CWBMEETSPASTROTHRESH\endcsname{\reviewed{}}
\expandafter\def\csname GW231002_143916_CWBMEETSPASTROTHRESH\endcsname{\reviewed{}}
\expandafter\def\csname GW231004_232346_CWBMEETSPASTROTHRESH\endcsname{\reviewed{}}
\expandafter\def\csname GW231005_021030_CWBMEETSPASTROTHRESH\endcsname{\reviewed{}}
\expandafter\def\csname GW231005_091549_CWBMEETSPASTROTHRESH\endcsname{\reviewed{\it }}
\expandafter\def\csname GW231005_144455_CWBMEETSPASTROTHRESH\endcsname{\reviewed{}}
\expandafter\def\csname GW231007_134720_CWBMEETSPASTROTHRESH\endcsname{\reviewed{}}
\expandafter\def\csname GW231008_142521_CWBMEETSPASTROTHRESH\endcsname{\reviewed{}}
\expandafter\def\csname GW231013_135504_CWBMEETSPASTROTHRESH\endcsname{\reviewed{}}
\expandafter\def\csname GW231014_040532_CWBMEETSPASTROTHRESH\endcsname{\reviewed{\it }}
\expandafter\def\csname GW231018_233037_CWBMEETSPASTROTHRESH\endcsname{\reviewed{}}
\expandafter\def\csname GW231020_142947_CWBMEETSPASTROTHRESH\endcsname{\reviewed{}}
\expandafter\def\csname GW231024_023603_CWBMEETSPASTROTHRESH\endcsname{\reviewed{}}
\expandafter\def\csname GW231025_142306_CWBMEETSPASTROTHRESH\endcsname{\reviewed{\it }}
\expandafter\def\csname GW231026_130704_CWBMEETSPASTROTHRESH\endcsname{\reviewed{}}
\expandafter\def\csname GW231028_153006_CWBMEETSPASTROTHRESH\endcsname{\reviewed{}}
\expandafter\def\csname GW231029_111508_CWBMEETSPASTROTHRESH\endcsname{\reviewed{}}
\expandafter\def\csname GW231102_052214_CWBMEETSPASTROTHRESH\endcsname{\reviewed{\it }}
\expandafter\def\csname GW231102_071736_CWBMEETSPASTROTHRESH\endcsname{\reviewed{}}
\expandafter\def\csname GW231102_232433_CWBMEETSPASTROTHRESH\endcsname{\reviewed{}}
\expandafter\def\csname GW231104_133418_CWBMEETSPASTROTHRESH\endcsname{\reviewed{}}
\expandafter\def\csname GW231108_125142_CWBMEETSPASTROTHRESH\endcsname{\reviewed{}}
\expandafter\def\csname GW231110_040320_CWBMEETSPASTROTHRESH\endcsname{\reviewed{}}
\expandafter\def\csname GW231113_062050_CWBMEETSPASTROTHRESH\endcsname{\reviewed{}}
\expandafter\def\csname GW231113_112825_CWBMEETSPASTROTHRESH\endcsname{\reviewed{}}
\expandafter\def\csname GW231113_122623_CWBMEETSPASTROTHRESH\endcsname{\reviewed{}}
\expandafter\def\csname GW231113_150041_CWBMEETSPASTROTHRESH\endcsname{\reviewed{}}
\expandafter\def\csname GW231113_200417_CWBMEETSPASTROTHRESH\endcsname{\reviewed{}}
\expandafter\def\csname GW231114_043211_CWBMEETSPASTROTHRESH\endcsname{\reviewed{}}
\expandafter\def\csname GW231118_005626_CWBMEETSPASTROTHRESH\endcsname{\reviewed{}}
\expandafter\def\csname GW231118_071402_CWBMEETSPASTROTHRESH\endcsname{\reviewed{}}
\expandafter\def\csname GW231118_090602_CWBMEETSPASTROTHRESH\endcsname{\reviewed{}}
\expandafter\def\csname GW231119_075248_CWBMEETSPASTROTHRESH\endcsname{\reviewed{\it }}
\expandafter\def\csname GW231120_022103_CWBMEETSPASTROTHRESH\endcsname{\reviewed{}}
\expandafter\def\csname GW231123_135430_CWBMEETSPASTROTHRESH\endcsname{\reviewed{}}
\expandafter\def\csname GW231126_010928_CWBMEETSPASTROTHRESH\endcsname{\reviewed{}}
\expandafter\def\csname GW231127_061546_CWBMEETSPASTROTHRESH\endcsname{\reviewed{}}
\expandafter\def\csname GW231127_165300_CWBMEETSPASTROTHRESH\endcsname{\reviewed{}}
\expandafter\def\csname GW231129_081745_CWBMEETSPASTROTHRESH\endcsname{\reviewed{}}
\expandafter\def\csname GW231204_090648_CWBMEETSPASTROTHRESH\endcsname{\reviewed{}}
\expandafter\def\csname GW231206_010629_CWBMEETSPASTROTHRESH\endcsname{\reviewed{\it }}
\expandafter\def\csname GW231206_233134_CWBMEETSPASTROTHRESH\endcsname{\reviewed{}}
\expandafter\def\csname GW231206_233901_CWBMEETSPASTROTHRESH\endcsname{\reviewed{}}
\expandafter\def\csname GW231213_111417_CWBMEETSPASTROTHRESH\endcsname{\reviewed{}}
\expandafter\def\csname GW231220_173406_CWBMEETSPASTROTHRESH\endcsname{\reviewed{\it }}
\expandafter\def\csname GW231221_135041_CWBMEETSPASTROTHRESH\endcsname{\reviewed{}}
\expandafter\def\csname GW231223_032836_CWBMEETSPASTROTHRESH\endcsname{\reviewed{}}
\expandafter\def\csname GW231223_075055_CWBMEETSPASTROTHRESH\endcsname{\reviewed{}}
\expandafter\def\csname GW231223_202619_CWBMEETSPASTROTHRESH\endcsname{\reviewed{}}
\expandafter\def\csname GW231224_024321_CWBMEETSPASTROTHRESH\endcsname{\reviewed{}}
\expandafter\def\csname GW231226_101520_CWBMEETSPASTROTHRESH\endcsname{\reviewed{}}
\expandafter\def\csname GW231230_170116_CWBMEETSPASTROTHRESH\endcsname{\reviewed{}}
\expandafter\def\csname GW231231_120147_CWBMEETSPASTROTHRESH\endcsname{\reviewed{}}
\expandafter\def\csname GW231231_154016_CWBMEETSPASTROTHRESH\endcsname{\reviewed{}}
\expandafter\def\csname GW240104_164932_CWBMEETSPASTROTHRESH\endcsname{\reviewed{}}
\expandafter\def\csname GW240105_151143_CWBMEETSPASTROTHRESH\endcsname{\reviewed{}}
\expandafter\def\csname GW240107_013215_CWBMEETSPASTROTHRESH\endcsname{\reviewed{}}
\expandafter\def\csname GW240109_050431_CWBMEETSPASTROTHRESH\endcsname{\reviewed{}}

\expandafter\def\csname GW230517_044807_CWBPBBH\endcsname{\reviewed{\text{--}}}
\expandafter\def\csname GW230518_125908_CWBPBBH\endcsname{\reviewed{\text{--}}}
\expandafter\def\csname GW230528_145129_CWBPBBH\endcsname{\reviewed{\text{--}}}
\expandafter\def\csname GW230529_181500_CWBPBBH\endcsname{\reviewed{\text{--}}}
\expandafter\def\csname GW230531_141100_CWBPBBH\endcsname{\reviewed{\text{--}}}
\expandafter\def\csname GW230601_224134_CWBPBBH\endcsname{\reviewed{\ensuremath{>0.99}}}
\expandafter\def\csname GW230603_174756_CWBPBBH\endcsname{\reviewed{\text{--}}}
\expandafter\def\csname GW230605_065343_CWBPBBH\endcsname{\reviewed{\ensuremath{<0.01}}}
\expandafter\def\csname GW230606_004305_CWBPBBH\endcsname{\reviewed{\ensuremath{>0.99}}}
\expandafter\def\csname GW230606_024545_CWBPBBH\endcsname{\reviewed{\text{--}}}
\expandafter\def\csname GW230606_065320_CWBPBBH\endcsname{\reviewed{\text{--}}}
\expandafter\def\csname GW230608_205047_CWBPBBH\endcsname{\reviewed{\ensuremath{>0.99}}}
\expandafter\def\csname GW230609_010824_CWBPBBH\endcsname{\reviewed{0.16}}
\expandafter\def\csname GW230609_064958_CWBPBBH\endcsname{\reviewed{\ensuremath{>0.99}}}
\expandafter\def\csname GW230610_061439_CWBPBBH\endcsname{\reviewed{\text{--}}}
\expandafter\def\csname GW230615_160825_CWBPBBH\endcsname{\reviewed{0.02}}
\expandafter\def\csname GW230618_102550_CWBPBBH\endcsname{\reviewed{\text{--}}}
\expandafter\def\csname GW230624_113103_CWBPBBH\endcsname{\reviewed{\ensuremath{>0.99}}}
\expandafter\def\csname GW230624_214944_CWBPBBH\endcsname{\reviewed{\text{--}}}
\expandafter\def\csname GW230625_211655_CWBPBBH\endcsname{\reviewed{\text{--}}}
\expandafter\def\csname GW230627_015337_CWBPBBH\endcsname{\reviewed{\ensuremath{>0.99}}}
\expandafter\def\csname GW230628_231200_CWBPBBH\endcsname{\reviewed{\ensuremath{>0.99}}}
\expandafter\def\csname GW230630_070659_CWBPBBH\endcsname{\reviewed{\text{--}}}
\expandafter\def\csname GW230630_125806_CWBPBBH\endcsname{\reviewed{0.97}}
\expandafter\def\csname GW230630_234532_CWBPBBH\endcsname{\reviewed{\text{--}}}
\expandafter\def\csname GW230702_162025_CWBPBBH\endcsname{\reviewed{\text{--}}}
\expandafter\def\csname GW230702_185453_CWBPBBH\endcsname{\reviewed{\ensuremath{>0.99}}}
\expandafter\def\csname GW230704_021211_CWBPBBH\endcsname{\reviewed{\text{--}}}
\expandafter\def\csname GW230704_212616_CWBPBBH\endcsname{\reviewed{0.14}}
\expandafter\def\csname GW230706_104333_CWBPBBH\endcsname{\reviewed{\text{--}}}
\expandafter\def\csname GW230707_124047_CWBPBBH\endcsname{\reviewed{\ensuremath{>0.99}}}
\expandafter\def\csname GW230708_053705_CWBPBBH\endcsname{\reviewed{\text{--}}}
\expandafter\def\csname GW230708_071859_CWBPBBH\endcsname{\reviewed{0.54}}
\expandafter\def\csname GW230708_230935_CWBPBBH\endcsname{\reviewed{0.80}}
\expandafter\def\csname GW230709_063445_CWBPBBH\endcsname{\reviewed{0.02}}
\expandafter\def\csname GW230709_122727_CWBPBBH\endcsname{\reviewed{\ensuremath{>0.99}}}
\expandafter\def\csname GW230712_090405_CWBPBBH\endcsname{\reviewed{\ensuremath{>0.99}}}
\expandafter\def\csname GW230717_102139_CWBPBBH\endcsname{\reviewed{\text{--}}}
\expandafter\def\csname GW230721_222634_CWBPBBH\endcsname{\reviewed{0.02}}
\expandafter\def\csname GW230723_084820_CWBPBBH\endcsname{\reviewed{0.65}}
\expandafter\def\csname GW230723_101834_CWBPBBH\endcsname{\reviewed{\text{--}}}
\expandafter\def\csname GW230726_002940_CWBPBBH\endcsname{\reviewed{\text{--}}}
\expandafter\def\csname GW230728_083628_CWBPBBH\endcsname{\reviewed{\text{--}}}
\expandafter\def\csname GW230729_082317_CWBPBBH\endcsname{\reviewed{\text{--}}}
\expandafter\def\csname GW230731_215307_CWBPBBH\endcsname{\reviewed{\text{--}}}
\expandafter\def\csname GW230803_033412_CWBPBBH\endcsname{\reviewed{0.68}}
\expandafter\def\csname GW230805_034249_CWBPBBH\endcsname{\reviewed{0.49}}
\expandafter\def\csname GW230806_204041_CWBPBBH\endcsname{\reviewed{\ensuremath{>0.99}}}
\expandafter\def\csname GW230807_205045_CWBPBBH\endcsname{\reviewed{0.20}}
\expandafter\def\csname GW230811_032116_CWBPBBH\endcsname{\reviewed{\ensuremath{>0.99}}}
\expandafter\def\csname GW230814_061920_CWBPBBH\endcsname{\reviewed{\ensuremath{>0.99}}}
\expandafter\def\csname GW230814_230901_CWBPBBH\endcsname{\reviewed{\text{--}}}
\expandafter\def\csname GW230817_212349_CWBPBBH\endcsname{\reviewed{\text{--}}}
\expandafter\def\csname GW230819_171910_CWBPBBH\endcsname{\reviewed{\ensuremath{>0.99}}}
\expandafter\def\csname GW230820_212515_CWBPBBH\endcsname{\reviewed{0.10}}
\expandafter\def\csname GW230822_230337_CWBPBBH\endcsname{\reviewed{0.07}}
\expandafter\def\csname GW230823_142524_CWBPBBH\endcsname{\reviewed{\text{--}}}
\expandafter\def\csname GW230824_033047_CWBPBBH\endcsname{\reviewed{\ensuremath{>0.99}}}
\expandafter\def\csname GW230824_135331_CWBPBBH\endcsname{\reviewed{0.58}}
\expandafter\def\csname GW230825_041334_CWBPBBH\endcsname{\reviewed{0.83}}
\expandafter\def\csname GW230830_064744_CWBPBBH\endcsname{\reviewed{\text{--}}}
\expandafter\def\csname GW230831_015414_CWBPBBH\endcsname{\reviewed{0.20}}
\expandafter\def\csname GW230831_134621_CWBPBBH\endcsname{\reviewed{\text{--}}}
\expandafter\def\csname GW230902_122814_CWBPBBH\endcsname{\reviewed{0.03}}
\expandafter\def\csname GW230902_150325_CWBPBBH\endcsname{\reviewed{\text{--}}}
\expandafter\def\csname GW230902_172430_CWBPBBH\endcsname{\reviewed{\text{--}}}
\expandafter\def\csname GW230902_224555_CWBPBBH\endcsname{\reviewed{\text{--}}}
\expandafter\def\csname GW230904_051013_CWBPBBH\endcsname{\reviewed{\text{--}}}
\expandafter\def\csname GW230904_152545_CWBPBBH\endcsname{\reviewed{\text{--}}}
\expandafter\def\csname GW230911_195324_CWBPBBH\endcsname{\reviewed{\text{--}}}
\expandafter\def\csname GW230914_111401_CWBPBBH\endcsname{\reviewed{\ensuremath{>0.99}}}
\expandafter\def\csname GW230919_215712_CWBPBBH\endcsname{\reviewed{\ensuremath{>0.99}}}
\expandafter\def\csname GW230920_064709_CWBPBBH\endcsname{\reviewed{\text{--}}}
\expandafter\def\csname GW230920_071124_CWBPBBH\endcsname{\reviewed{\ensuremath{>0.99}}}
\expandafter\def\csname GW230922_020344_CWBPBBH\endcsname{\reviewed{\ensuremath{>0.99}}}
\expandafter\def\csname GW230922_040658_CWBPBBH\endcsname{\reviewed{\ensuremath{>0.99}}}
\expandafter\def\csname GW230924_124453_CWBPBBH\endcsname{\reviewed{\ensuremath{>0.99}}}
\expandafter\def\csname GW230925_143957_CWBPBBH\endcsname{\reviewed{0.20}}
\expandafter\def\csname GW230927_043729_CWBPBBH\endcsname{\reviewed{\ensuremath{>0.99}}}
\expandafter\def\csname GW230927_153832_CWBPBBH\endcsname{\reviewed{\ensuremath{>0.99}}}
\expandafter\def\csname GW230928_215827_CWBPBBH\endcsname{\reviewed{\ensuremath{>0.99}}}
\expandafter\def\csname GW230930_110730_CWBPBBH\endcsname{\reviewed{0.58}}
\expandafter\def\csname GW231001_140220_CWBPBBH\endcsname{\reviewed{\ensuremath{>0.99}}}
\expandafter\def\csname GW231002_143916_CWBPBBH\endcsname{\reviewed{\text{--}}}
\expandafter\def\csname GW231004_232346_CWBPBBH\endcsname{\reviewed{0.97}}
\expandafter\def\csname GW231005_021030_CWBPBBH\endcsname{\reviewed{\ensuremath{>0.99}}}
\expandafter\def\csname GW231005_091549_CWBPBBH\endcsname{\reviewed{0.13}}
\expandafter\def\csname GW231005_144455_CWBPBBH\endcsname{\reviewed{\text{--}}}
\expandafter\def\csname GW231007_134720_CWBPBBH\endcsname{\reviewed{\text{--}}}
\expandafter\def\csname GW231008_142521_CWBPBBH\endcsname{\reviewed{\text{--}}}
\expandafter\def\csname GW231013_135504_CWBPBBH\endcsname{\reviewed{\text{--}}}
\expandafter\def\csname GW231014_040532_CWBPBBH\endcsname{\reviewed{0.23}}
\expandafter\def\csname GW231018_233037_CWBPBBH\endcsname{\reviewed{\text{--}}}
\expandafter\def\csname GW231020_142947_CWBPBBH\endcsname{\reviewed{\text{--}}}
\expandafter\def\csname GW231024_023603_CWBPBBH\endcsname{\reviewed{\text{--}}}
\expandafter\def\csname GW231025_142306_CWBPBBH\endcsname{\reviewed{0.01}}
\expandafter\def\csname GW231026_130704_CWBPBBH\endcsname{\reviewed{\text{--}}}
\expandafter\def\csname GW231028_153006_CWBPBBH\endcsname{\reviewed{\ensuremath{>0.99}}}
\expandafter\def\csname GW231029_111508_CWBPBBH\endcsname{\reviewed{\text{--}}}
\expandafter\def\csname GW231102_052214_CWBPBBH\endcsname{\reviewed{0.11}}
\expandafter\def\csname GW231102_071736_CWBPBBH\endcsname{\reviewed{\ensuremath{>0.99}}}
\expandafter\def\csname GW231102_232433_CWBPBBH\endcsname{\reviewed{\text{--}}}
\expandafter\def\csname GW231104_133418_CWBPBBH\endcsname{\reviewed{\text{--}}}
\expandafter\def\csname GW231108_125142_CWBPBBH\endcsname{\reviewed{\ensuremath{>0.99}}}
\expandafter\def\csname GW231110_040320_CWBPBBH\endcsname{\reviewed{\text{--}}}
\expandafter\def\csname GW231113_062050_CWBPBBH\endcsname{\reviewed{\text{--}}}
\expandafter\def\csname GW231113_112825_CWBPBBH\endcsname{\reviewed{\text{--}}}
\expandafter\def\csname GW231113_122623_CWBPBBH\endcsname{\reviewed{\text{--}}}
\expandafter\def\csname GW231113_150041_CWBPBBH\endcsname{\reviewed{0.81}}
\expandafter\def\csname GW231113_200417_CWBPBBH\endcsname{\reviewed{\text{--}}}
\expandafter\def\csname GW231114_043211_CWBPBBH\endcsname{\reviewed{\text{--}}}
\expandafter\def\csname GW231118_005626_CWBPBBH\endcsname{\reviewed{\text{--}}}
\expandafter\def\csname GW231118_071402_CWBPBBH\endcsname{\reviewed{\ensuremath{>0.99}}}
\expandafter\def\csname GW231118_090602_CWBPBBH\endcsname{\reviewed{\text{--}}}
\expandafter\def\csname GW231119_075248_CWBPBBH\endcsname{\reviewed{0.30}}
\expandafter\def\csname GW231120_022103_CWBPBBH\endcsname{\reviewed{\text{--}}}
\expandafter\def\csname GW231123_135430_CWBPBBH\endcsname{\reviewed{\ensuremath{>0.99}}}
\expandafter\def\csname GW231126_010928_CWBPBBH\endcsname{\reviewed{0.67}}
\expandafter\def\csname GW231127_061546_CWBPBBH\endcsname{\reviewed{\text{--}}}
\expandafter\def\csname GW231127_165300_CWBPBBH\endcsname{\reviewed{\ensuremath{>0.99}}}
\expandafter\def\csname GW231129_081745_CWBPBBH\endcsname{\reviewed{\ensuremath{>0.99}}}
\expandafter\def\csname GW231204_090648_CWBPBBH\endcsname{\reviewed{\text{--}}}
\expandafter\def\csname GW231206_010629_CWBPBBH\endcsname{\reviewed{0.46}}
\expandafter\def\csname GW231206_233134_CWBPBBH\endcsname{\reviewed{\ensuremath{>0.99}}}
\expandafter\def\csname GW231206_233901_CWBPBBH\endcsname{\reviewed{\ensuremath{>0.99}}}
\expandafter\def\csname GW231213_111417_CWBPBBH\endcsname{\reviewed{\ensuremath{>0.99}}}
\expandafter\def\csname GW231220_173406_CWBPBBH\endcsname{\reviewed{0.16}}
\expandafter\def\csname GW231221_135041_CWBPBBH\endcsname{\reviewed{0.96}}
\expandafter\def\csname GW231223_032836_CWBPBBH\endcsname{\reviewed{\ensuremath{>0.99}}}
\expandafter\def\csname GW231223_075055_CWBPBBH\endcsname{\reviewed{\text{--}}}
\expandafter\def\csname GW231223_202619_CWBPBBH\endcsname{\reviewed{\text{--}}}
\expandafter\def\csname GW231224_024321_CWBPBBH\endcsname{\reviewed{\text{--}}}
\expandafter\def\csname GW231226_101520_CWBPBBH\endcsname{\reviewed{\ensuremath{>0.99}}}
\expandafter\def\csname GW231230_170116_CWBPBBH\endcsname{\reviewed{0.96}}
\expandafter\def\csname GW231231_120147_CWBPBBH\endcsname{\reviewed{0.61}}
\expandafter\def\csname GW231231_154016_CWBPBBH\endcsname{\reviewed{\text{--}}}
\expandafter\def\csname GW240104_164932_CWBPBBH\endcsname{\reviewed{\text{--}}}
\expandafter\def\csname GW240105_151143_CWBPBBH\endcsname{\reviewed{\text{--}}}
\expandafter\def\csname GW240107_013215_CWBPBBH\endcsname{\reviewed{0.95}}
\expandafter\def\csname GW240109_050431_CWBPBBH\endcsname{\reviewed{\text{--}}}

\expandafter\def\csname GW230517_044807_CWBPBNS\endcsname{\reviewed{\text{--}}}
\expandafter\def\csname GW230518_125908_CWBPBNS\endcsname{\reviewed{\text{--}}}
\expandafter\def\csname GW230528_145129_CWBPBNS\endcsname{\reviewed{\text{--}}}
\expandafter\def\csname GW230529_181500_CWBPBNS\endcsname{\reviewed{\text{--}}}
\expandafter\def\csname GW230531_141100_CWBPBNS\endcsname{\reviewed{\text{--}}}
\expandafter\def\csname GW230601_224134_CWBPBNS\endcsname{\reviewed{\ensuremath{<0.01}}}
\expandafter\def\csname GW230603_174756_CWBPBNS\endcsname{\reviewed{\text{--}}}
\expandafter\def\csname GW230605_065343_CWBPBNS\endcsname{\reviewed{\ensuremath{<0.01}}}
\expandafter\def\csname GW230606_004305_CWBPBNS\endcsname{\reviewed{\ensuremath{<0.01}}}
\expandafter\def\csname GW230606_024545_CWBPBNS\endcsname{\reviewed{\text{--}}}
\expandafter\def\csname GW230606_065320_CWBPBNS\endcsname{\reviewed{\text{--}}}
\expandafter\def\csname GW230608_205047_CWBPBNS\endcsname{\reviewed{\ensuremath{<0.01}}}
\expandafter\def\csname GW230609_010824_CWBPBNS\endcsname{\reviewed{\ensuremath{<0.01}}}
\expandafter\def\csname GW230609_064958_CWBPBNS\endcsname{\reviewed{\ensuremath{<0.01}}}
\expandafter\def\csname GW230610_061439_CWBPBNS\endcsname{\reviewed{\text{--}}}
\expandafter\def\csname GW230615_160825_CWBPBNS\endcsname{\reviewed{\ensuremath{<0.01}}}
\expandafter\def\csname GW230618_102550_CWBPBNS\endcsname{\reviewed{\text{--}}}
\expandafter\def\csname GW230624_113103_CWBPBNS\endcsname{\reviewed{\ensuremath{<0.01}}}
\expandafter\def\csname GW230624_214944_CWBPBNS\endcsname{\reviewed{\text{--}}}
\expandafter\def\csname GW230625_211655_CWBPBNS\endcsname{\reviewed{\text{--}}}
\expandafter\def\csname GW230627_015337_CWBPBNS\endcsname{\reviewed{\ensuremath{<0.01}}}
\expandafter\def\csname GW230628_231200_CWBPBNS\endcsname{\reviewed{\ensuremath{<0.01}}}
\expandafter\def\csname GW230630_070659_CWBPBNS\endcsname{\reviewed{\text{--}}}
\expandafter\def\csname GW230630_125806_CWBPBNS\endcsname{\reviewed{\ensuremath{<0.01}}}
\expandafter\def\csname GW230630_234532_CWBPBNS\endcsname{\reviewed{\text{--}}}
\expandafter\def\csname GW230702_162025_CWBPBNS\endcsname{\reviewed{\text{--}}}
\expandafter\def\csname GW230702_185453_CWBPBNS\endcsname{\reviewed{\ensuremath{<0.01}}}
\expandafter\def\csname GW230704_021211_CWBPBNS\endcsname{\reviewed{\text{--}}}
\expandafter\def\csname GW230704_212616_CWBPBNS\endcsname{\reviewed{\ensuremath{<0.01}}}
\expandafter\def\csname GW230706_104333_CWBPBNS\endcsname{\reviewed{\text{--}}}
\expandafter\def\csname GW230707_124047_CWBPBNS\endcsname{\reviewed{\ensuremath{<0.01}}}
\expandafter\def\csname GW230708_053705_CWBPBNS\endcsname{\reviewed{\text{--}}}
\expandafter\def\csname GW230708_071859_CWBPBNS\endcsname{\reviewed{\ensuremath{<0.01}}}
\expandafter\def\csname GW230708_230935_CWBPBNS\endcsname{\reviewed{\ensuremath{<0.01}}}
\expandafter\def\csname GW230709_063445_CWBPBNS\endcsname{\reviewed{\ensuremath{<0.01}}}
\expandafter\def\csname GW230709_122727_CWBPBNS\endcsname{\reviewed{\ensuremath{<0.01}}}
\expandafter\def\csname GW230712_090405_CWBPBNS\endcsname{\reviewed{\ensuremath{<0.01}}}
\expandafter\def\csname GW230717_102139_CWBPBNS\endcsname{\reviewed{\text{--}}}
\expandafter\def\csname GW230721_222634_CWBPBNS\endcsname{\reviewed{\ensuremath{<0.01}}}
\expandafter\def\csname GW230723_084820_CWBPBNS\endcsname{\reviewed{\ensuremath{<0.01}}}
\expandafter\def\csname GW230723_101834_CWBPBNS\endcsname{\reviewed{\text{--}}}
\expandafter\def\csname GW230726_002940_CWBPBNS\endcsname{\reviewed{\text{--}}}
\expandafter\def\csname GW230728_083628_CWBPBNS\endcsname{\reviewed{\text{--}}}
\expandafter\def\csname GW230729_082317_CWBPBNS\endcsname{\reviewed{\text{--}}}
\expandafter\def\csname GW230731_215307_CWBPBNS\endcsname{\reviewed{\text{--}}}
\expandafter\def\csname GW230803_033412_CWBPBNS\endcsname{\reviewed{\ensuremath{<0.01}}}
\expandafter\def\csname GW230805_034249_CWBPBNS\endcsname{\reviewed{\ensuremath{<0.01}}}
\expandafter\def\csname GW230806_204041_CWBPBNS\endcsname{\reviewed{\ensuremath{<0.01}}}
\expandafter\def\csname GW230807_205045_CWBPBNS\endcsname{\reviewed{\ensuremath{<0.01}}}
\expandafter\def\csname GW230811_032116_CWBPBNS\endcsname{\reviewed{\ensuremath{<0.01}}}
\expandafter\def\csname GW230814_061920_CWBPBNS\endcsname{\reviewed{\ensuremath{<0.01}}}
\expandafter\def\csname GW230814_230901_CWBPBNS\endcsname{\reviewed{\text{--}}}
\expandafter\def\csname GW230817_212349_CWBPBNS\endcsname{\reviewed{\text{--}}}
\expandafter\def\csname GW230819_171910_CWBPBNS\endcsname{\reviewed{\ensuremath{<0.01}}}
\expandafter\def\csname GW230820_212515_CWBPBNS\endcsname{\reviewed{\ensuremath{<0.01}}}
\expandafter\def\csname GW230822_230337_CWBPBNS\endcsname{\reviewed{\ensuremath{<0.01}}}
\expandafter\def\csname GW230823_142524_CWBPBNS\endcsname{\reviewed{\text{--}}}
\expandafter\def\csname GW230824_033047_CWBPBNS\endcsname{\reviewed{\ensuremath{<0.01}}}
\expandafter\def\csname GW230824_135331_CWBPBNS\endcsname{\reviewed{\ensuremath{<0.01}}}
\expandafter\def\csname GW230825_041334_CWBPBNS\endcsname{\reviewed{\ensuremath{<0.01}}}
\expandafter\def\csname GW230830_064744_CWBPBNS\endcsname{\reviewed{\text{--}}}
\expandafter\def\csname GW230831_015414_CWBPBNS\endcsname{\reviewed{\ensuremath{<0.01}}}
\expandafter\def\csname GW230831_134621_CWBPBNS\endcsname{\reviewed{\text{--}}}
\expandafter\def\csname GW230902_122814_CWBPBNS\endcsname{\reviewed{\ensuremath{<0.01}}}
\expandafter\def\csname GW230902_150325_CWBPBNS\endcsname{\reviewed{\text{--}}}
\expandafter\def\csname GW230902_172430_CWBPBNS\endcsname{\reviewed{\text{--}}}
\expandafter\def\csname GW230902_224555_CWBPBNS\endcsname{\reviewed{\text{--}}}
\expandafter\def\csname GW230904_051013_CWBPBNS\endcsname{\reviewed{\text{--}}}
\expandafter\def\csname GW230904_152545_CWBPBNS\endcsname{\reviewed{\text{--}}}
\expandafter\def\csname GW230911_195324_CWBPBNS\endcsname{\reviewed{\text{--}}}
\expandafter\def\csname GW230914_111401_CWBPBNS\endcsname{\reviewed{\ensuremath{<0.01}}}
\expandafter\def\csname GW230919_215712_CWBPBNS\endcsname{\reviewed{\ensuremath{<0.01}}}
\expandafter\def\csname GW230920_064709_CWBPBNS\endcsname{\reviewed{\text{--}}}
\expandafter\def\csname GW230920_071124_CWBPBNS\endcsname{\reviewed{\ensuremath{<0.01}}}
\expandafter\def\csname GW230922_020344_CWBPBNS\endcsname{\reviewed{\ensuremath{<0.01}}}
\expandafter\def\csname GW230922_040658_CWBPBNS\endcsname{\reviewed{\ensuremath{<0.01}}}
\expandafter\def\csname GW230924_124453_CWBPBNS\endcsname{\reviewed{\ensuremath{<0.01}}}
\expandafter\def\csname GW230925_143957_CWBPBNS\endcsname{\reviewed{\ensuremath{<0.01}}}
\expandafter\def\csname GW230927_043729_CWBPBNS\endcsname{\reviewed{\ensuremath{<0.01}}}
\expandafter\def\csname GW230927_153832_CWBPBNS\endcsname{\reviewed{\ensuremath{<0.01}}}
\expandafter\def\csname GW230928_215827_CWBPBNS\endcsname{\reviewed{\ensuremath{<0.01}}}
\expandafter\def\csname GW230930_110730_CWBPBNS\endcsname{\reviewed{\ensuremath{<0.01}}}
\expandafter\def\csname GW231001_140220_CWBPBNS\endcsname{\reviewed{\ensuremath{<0.01}}}
\expandafter\def\csname GW231002_143916_CWBPBNS\endcsname{\reviewed{\text{--}}}
\expandafter\def\csname GW231004_232346_CWBPBNS\endcsname{\reviewed{\ensuremath{<0.01}}}
\expandafter\def\csname GW231005_021030_CWBPBNS\endcsname{\reviewed{\ensuremath{<0.01}}}
\expandafter\def\csname GW231005_091549_CWBPBNS\endcsname{\reviewed{\ensuremath{<0.01}}}
\expandafter\def\csname GW231005_144455_CWBPBNS\endcsname{\reviewed{\text{--}}}
\expandafter\def\csname GW231007_134720_CWBPBNS\endcsname{\reviewed{\text{--}}}
\expandafter\def\csname GW231008_142521_CWBPBNS\endcsname{\reviewed{\text{--}}}
\expandafter\def\csname GW231013_135504_CWBPBNS\endcsname{\reviewed{\text{--}}}
\expandafter\def\csname GW231014_040532_CWBPBNS\endcsname{\reviewed{\ensuremath{<0.01}}}
\expandafter\def\csname GW231018_233037_CWBPBNS\endcsname{\reviewed{\text{--}}}
\expandafter\def\csname GW231020_142947_CWBPBNS\endcsname{\reviewed{\text{--}}}
\expandafter\def\csname GW231024_023603_CWBPBNS\endcsname{\reviewed{\text{--}}}
\expandafter\def\csname GW231025_142306_CWBPBNS\endcsname{\reviewed{\ensuremath{<0.01}}}
\expandafter\def\csname GW231026_130704_CWBPBNS\endcsname{\reviewed{\text{--}}}
\expandafter\def\csname GW231028_153006_CWBPBNS\endcsname{\reviewed{\ensuremath{<0.01}}}
\expandafter\def\csname GW231029_111508_CWBPBNS\endcsname{\reviewed{\text{--}}}
\expandafter\def\csname GW231102_052214_CWBPBNS\endcsname{\reviewed{\ensuremath{<0.01}}}
\expandafter\def\csname GW231102_071736_CWBPBNS\endcsname{\reviewed{\ensuremath{<0.01}}}
\expandafter\def\csname GW231102_232433_CWBPBNS\endcsname{\reviewed{\text{--}}}
\expandafter\def\csname GW231104_133418_CWBPBNS\endcsname{\reviewed{\text{--}}}
\expandafter\def\csname GW231108_125142_CWBPBNS\endcsname{\reviewed{\ensuremath{<0.01}}}
\expandafter\def\csname GW231110_040320_CWBPBNS\endcsname{\reviewed{\text{--}}}
\expandafter\def\csname GW231113_062050_CWBPBNS\endcsname{\reviewed{\text{--}}}
\expandafter\def\csname GW231113_112825_CWBPBNS\endcsname{\reviewed{\text{--}}}
\expandafter\def\csname GW231113_122623_CWBPBNS\endcsname{\reviewed{\text{--}}}
\expandafter\def\csname GW231113_150041_CWBPBNS\endcsname{\reviewed{\ensuremath{<0.01}}}
\expandafter\def\csname GW231113_200417_CWBPBNS\endcsname{\reviewed{\text{--}}}
\expandafter\def\csname GW231114_043211_CWBPBNS\endcsname{\reviewed{\text{--}}}
\expandafter\def\csname GW231118_005626_CWBPBNS\endcsname{\reviewed{\text{--}}}
\expandafter\def\csname GW231118_071402_CWBPBNS\endcsname{\reviewed{\ensuremath{<0.01}}}
\expandafter\def\csname GW231118_090602_CWBPBNS\endcsname{\reviewed{\text{--}}}
\expandafter\def\csname GW231119_075248_CWBPBNS\endcsname{\reviewed{\ensuremath{<0.01}}}
\expandafter\def\csname GW231120_022103_CWBPBNS\endcsname{\reviewed{\text{--}}}
\expandafter\def\csname GW231123_135430_CWBPBNS\endcsname{\reviewed{\ensuremath{<0.01}}}
\expandafter\def\csname GW231126_010928_CWBPBNS\endcsname{\reviewed{\ensuremath{<0.01}}}
\expandafter\def\csname GW231127_061546_CWBPBNS\endcsname{\reviewed{\text{--}}}
\expandafter\def\csname GW231127_165300_CWBPBNS\endcsname{\reviewed{\ensuremath{<0.01}}}
\expandafter\def\csname GW231129_081745_CWBPBNS\endcsname{\reviewed{\ensuremath{<0.01}}}
\expandafter\def\csname GW231204_090648_CWBPBNS\endcsname{\reviewed{\text{--}}}
\expandafter\def\csname GW231206_010629_CWBPBNS\endcsname{\reviewed{\ensuremath{<0.01}}}
\expandafter\def\csname GW231206_233134_CWBPBNS\endcsname{\reviewed{\ensuremath{<0.01}}}
\expandafter\def\csname GW231206_233901_CWBPBNS\endcsname{\reviewed{\ensuremath{<0.01}}}
\expandafter\def\csname GW231213_111417_CWBPBNS\endcsname{\reviewed{\ensuremath{<0.01}}}
\expandafter\def\csname GW231220_173406_CWBPBNS\endcsname{\reviewed{\ensuremath{<0.01}}}
\expandafter\def\csname GW231221_135041_CWBPBNS\endcsname{\reviewed{\ensuremath{<0.01}}}
\expandafter\def\csname GW231223_032836_CWBPBNS\endcsname{\reviewed{\ensuremath{<0.01}}}
\expandafter\def\csname GW231223_075055_CWBPBNS\endcsname{\reviewed{\text{--}}}
\expandafter\def\csname GW231223_202619_CWBPBNS\endcsname{\reviewed{\text{--}}}
\expandafter\def\csname GW231224_024321_CWBPBNS\endcsname{\reviewed{\text{--}}}
\expandafter\def\csname GW231226_101520_CWBPBNS\endcsname{\reviewed{\ensuremath{<0.01}}}
\expandafter\def\csname GW231230_170116_CWBPBNS\endcsname{\reviewed{\ensuremath{<0.01}}}
\expandafter\def\csname GW231231_120147_CWBPBNS\endcsname{\reviewed{\ensuremath{<0.01}}}
\expandafter\def\csname GW231231_154016_CWBPBNS\endcsname{\reviewed{\text{--}}}
\expandafter\def\csname GW240104_164932_CWBPBNS\endcsname{\reviewed{\text{--}}}
\expandafter\def\csname GW240105_151143_CWBPBNS\endcsname{\reviewed{\text{--}}}
\expandafter\def\csname GW240107_013215_CWBPBNS\endcsname{\reviewed{\ensuremath{<0.01}}}
\expandafter\def\csname GW240109_050431_CWBPBNS\endcsname{\reviewed{\text{--}}}

\expandafter\def\csname GW230517_044807_CWBPNSBH\endcsname{\reviewed{\text{--}}}
\expandafter\def\csname GW230518_125908_CWBPNSBH\endcsname{\reviewed{\text{--}}}
\expandafter\def\csname GW230528_145129_CWBPNSBH\endcsname{\reviewed{\text{--}}}
\expandafter\def\csname GW230529_181500_CWBPNSBH\endcsname{\reviewed{\text{--}}}
\expandafter\def\csname GW230531_141100_CWBPNSBH\endcsname{\reviewed{\text{--}}}
\expandafter\def\csname GW230601_224134_CWBPNSBH\endcsname{\reviewed{\ensuremath{<0.01}}}
\expandafter\def\csname GW230603_174756_CWBPNSBH\endcsname{\reviewed{\text{--}}}
\expandafter\def\csname GW230605_065343_CWBPNSBH\endcsname{\reviewed{\ensuremath{<0.01}}}
\expandafter\def\csname GW230606_004305_CWBPNSBH\endcsname{\reviewed{\ensuremath{<0.01}}}
\expandafter\def\csname GW230606_024545_CWBPNSBH\endcsname{\reviewed{\text{--}}}
\expandafter\def\csname GW230606_065320_CWBPNSBH\endcsname{\reviewed{\text{--}}}
\expandafter\def\csname GW230608_205047_CWBPNSBH\endcsname{\reviewed{\ensuremath{<0.01}}}
\expandafter\def\csname GW230609_010824_CWBPNSBH\endcsname{\reviewed{\ensuremath{<0.01}}}
\expandafter\def\csname GW230609_064958_CWBPNSBH\endcsname{\reviewed{\ensuremath{<0.01}}}
\expandafter\def\csname GW230610_061439_CWBPNSBH\endcsname{\reviewed{\text{--}}}
\expandafter\def\csname GW230615_160825_CWBPNSBH\endcsname{\reviewed{\ensuremath{<0.01}}}
\expandafter\def\csname GW230618_102550_CWBPNSBH\endcsname{\reviewed{\text{--}}}
\expandafter\def\csname GW230624_113103_CWBPNSBH\endcsname{\reviewed{\ensuremath{<0.01}}}
\expandafter\def\csname GW230624_214944_CWBPNSBH\endcsname{\reviewed{\text{--}}}
\expandafter\def\csname GW230625_211655_CWBPNSBH\endcsname{\reviewed{\text{--}}}
\expandafter\def\csname GW230627_015337_CWBPNSBH\endcsname{\reviewed{\ensuremath{<0.01}}}
\expandafter\def\csname GW230628_231200_CWBPNSBH\endcsname{\reviewed{\ensuremath{<0.01}}}
\expandafter\def\csname GW230630_070659_CWBPNSBH\endcsname{\reviewed{\text{--}}}
\expandafter\def\csname GW230630_125806_CWBPNSBH\endcsname{\reviewed{\ensuremath{<0.01}}}
\expandafter\def\csname GW230630_234532_CWBPNSBH\endcsname{\reviewed{\text{--}}}
\expandafter\def\csname GW230702_162025_CWBPNSBH\endcsname{\reviewed{\text{--}}}
\expandafter\def\csname GW230702_185453_CWBPNSBH\endcsname{\reviewed{\ensuremath{<0.01}}}
\expandafter\def\csname GW230704_021211_CWBPNSBH\endcsname{\reviewed{\text{--}}}
\expandafter\def\csname GW230704_212616_CWBPNSBH\endcsname{\reviewed{\ensuremath{<0.01}}}
\expandafter\def\csname GW230706_104333_CWBPNSBH\endcsname{\reviewed{\text{--}}}
\expandafter\def\csname GW230707_124047_CWBPNSBH\endcsname{\reviewed{\ensuremath{<0.01}}}
\expandafter\def\csname GW230708_053705_CWBPNSBH\endcsname{\reviewed{\text{--}}}
\expandafter\def\csname GW230708_071859_CWBPNSBH\endcsname{\reviewed{\ensuremath{<0.01}}}
\expandafter\def\csname GW230708_230935_CWBPNSBH\endcsname{\reviewed{\ensuremath{<0.01}}}
\expandafter\def\csname GW230709_063445_CWBPNSBH\endcsname{\reviewed{\ensuremath{<0.01}}}
\expandafter\def\csname GW230709_122727_CWBPNSBH\endcsname{\reviewed{\ensuremath{<0.01}}}
\expandafter\def\csname GW230712_090405_CWBPNSBH\endcsname{\reviewed{\ensuremath{<0.01}}}
\expandafter\def\csname GW230717_102139_CWBPNSBH\endcsname{\reviewed{\text{--}}}
\expandafter\def\csname GW230721_222634_CWBPNSBH\endcsname{\reviewed{\ensuremath{<0.01}}}
\expandafter\def\csname GW230723_084820_CWBPNSBH\endcsname{\reviewed{\ensuremath{<0.01}}}
\expandafter\def\csname GW230723_101834_CWBPNSBH\endcsname{\reviewed{\text{--}}}
\expandafter\def\csname GW230726_002940_CWBPNSBH\endcsname{\reviewed{\text{--}}}
\expandafter\def\csname GW230728_083628_CWBPNSBH\endcsname{\reviewed{\text{--}}}
\expandafter\def\csname GW230729_082317_CWBPNSBH\endcsname{\reviewed{\text{--}}}
\expandafter\def\csname GW230731_215307_CWBPNSBH\endcsname{\reviewed{\text{--}}}
\expandafter\def\csname GW230803_033412_CWBPNSBH\endcsname{\reviewed{\ensuremath{<0.01}}}
\expandafter\def\csname GW230805_034249_CWBPNSBH\endcsname{\reviewed{\ensuremath{<0.01}}}
\expandafter\def\csname GW230806_204041_CWBPNSBH\endcsname{\reviewed{\ensuremath{<0.01}}}
\expandafter\def\csname GW230807_205045_CWBPNSBH\endcsname{\reviewed{\ensuremath{<0.01}}}
\expandafter\def\csname GW230811_032116_CWBPNSBH\endcsname{\reviewed{\ensuremath{<0.01}}}
\expandafter\def\csname GW230814_061920_CWBPNSBH\endcsname{\reviewed{\ensuremath{<0.01}}}
\expandafter\def\csname GW230814_230901_CWBPNSBH\endcsname{\reviewed{\text{--}}}
\expandafter\def\csname GW230817_212349_CWBPNSBH\endcsname{\reviewed{\text{--}}}
\expandafter\def\csname GW230819_171910_CWBPNSBH\endcsname{\reviewed{\ensuremath{<0.01}}}
\expandafter\def\csname GW230820_212515_CWBPNSBH\endcsname{\reviewed{\ensuremath{<0.01}}}
\expandafter\def\csname GW230822_230337_CWBPNSBH\endcsname{\reviewed{\ensuremath{<0.01}}}
\expandafter\def\csname GW230823_142524_CWBPNSBH\endcsname{\reviewed{\text{--}}}
\expandafter\def\csname GW230824_033047_CWBPNSBH\endcsname{\reviewed{\ensuremath{<0.01}}}
\expandafter\def\csname GW230824_135331_CWBPNSBH\endcsname{\reviewed{\ensuremath{<0.01}}}
\expandafter\def\csname GW230825_041334_CWBPNSBH\endcsname{\reviewed{\ensuremath{<0.01}}}
\expandafter\def\csname GW230830_064744_CWBPNSBH\endcsname{\reviewed{\text{--}}}
\expandafter\def\csname GW230831_015414_CWBPNSBH\endcsname{\reviewed{\ensuremath{<0.01}}}
\expandafter\def\csname GW230831_134621_CWBPNSBH\endcsname{\reviewed{\text{--}}}
\expandafter\def\csname GW230902_122814_CWBPNSBH\endcsname{\reviewed{\ensuremath{<0.01}}}
\expandafter\def\csname GW230902_150325_CWBPNSBH\endcsname{\reviewed{\text{--}}}
\expandafter\def\csname GW230902_172430_CWBPNSBH\endcsname{\reviewed{\text{--}}}
\expandafter\def\csname GW230902_224555_CWBPNSBH\endcsname{\reviewed{\text{--}}}
\expandafter\def\csname GW230904_051013_CWBPNSBH\endcsname{\reviewed{\text{--}}}
\expandafter\def\csname GW230904_152545_CWBPNSBH\endcsname{\reviewed{\text{--}}}
\expandafter\def\csname GW230911_195324_CWBPNSBH\endcsname{\reviewed{\text{--}}}
\expandafter\def\csname GW230914_111401_CWBPNSBH\endcsname{\reviewed{\ensuremath{<0.01}}}
\expandafter\def\csname GW230919_215712_CWBPNSBH\endcsname{\reviewed{\ensuremath{<0.01}}}
\expandafter\def\csname GW230920_064709_CWBPNSBH\endcsname{\reviewed{\text{--}}}
\expandafter\def\csname GW230920_071124_CWBPNSBH\endcsname{\reviewed{\ensuremath{<0.01}}}
\expandafter\def\csname GW230922_020344_CWBPNSBH\endcsname{\reviewed{\ensuremath{<0.01}}}
\expandafter\def\csname GW230922_040658_CWBPNSBH\endcsname{\reviewed{\ensuremath{<0.01}}}
\expandafter\def\csname GW230924_124453_CWBPNSBH\endcsname{\reviewed{\ensuremath{<0.01}}}
\expandafter\def\csname GW230925_143957_CWBPNSBH\endcsname{\reviewed{\ensuremath{<0.01}}}
\expandafter\def\csname GW230927_043729_CWBPNSBH\endcsname{\reviewed{\ensuremath{<0.01}}}
\expandafter\def\csname GW230927_153832_CWBPNSBH\endcsname{\reviewed{\ensuremath{<0.01}}}
\expandafter\def\csname GW230928_215827_CWBPNSBH\endcsname{\reviewed{\ensuremath{<0.01}}}
\expandafter\def\csname GW230930_110730_CWBPNSBH\endcsname{\reviewed{\ensuremath{<0.01}}}
\expandafter\def\csname GW231001_140220_CWBPNSBH\endcsname{\reviewed{\ensuremath{<0.01}}}
\expandafter\def\csname GW231002_143916_CWBPNSBH\endcsname{\reviewed{\text{--}}}
\expandafter\def\csname GW231004_232346_CWBPNSBH\endcsname{\reviewed{\ensuremath{<0.01}}}
\expandafter\def\csname GW231005_021030_CWBPNSBH\endcsname{\reviewed{\ensuremath{<0.01}}}
\expandafter\def\csname GW231005_091549_CWBPNSBH\endcsname{\reviewed{\ensuremath{<0.01}}}
\expandafter\def\csname GW231005_144455_CWBPNSBH\endcsname{\reviewed{\text{--}}}
\expandafter\def\csname GW231007_134720_CWBPNSBH\endcsname{\reviewed{\text{--}}}
\expandafter\def\csname GW231008_142521_CWBPNSBH\endcsname{\reviewed{\text{--}}}
\expandafter\def\csname GW231013_135504_CWBPNSBH\endcsname{\reviewed{\text{--}}}
\expandafter\def\csname GW231014_040532_CWBPNSBH\endcsname{\reviewed{\ensuremath{<0.01}}}
\expandafter\def\csname GW231018_233037_CWBPNSBH\endcsname{\reviewed{\text{--}}}
\expandafter\def\csname GW231020_142947_CWBPNSBH\endcsname{\reviewed{\text{--}}}
\expandafter\def\csname GW231024_023603_CWBPNSBH\endcsname{\reviewed{\text{--}}}
\expandafter\def\csname GW231025_142306_CWBPNSBH\endcsname{\reviewed{\ensuremath{<0.01}}}
\expandafter\def\csname GW231026_130704_CWBPNSBH\endcsname{\reviewed{\text{--}}}
\expandafter\def\csname GW231028_153006_CWBPNSBH\endcsname{\reviewed{\ensuremath{<0.01}}}
\expandafter\def\csname GW231029_111508_CWBPNSBH\endcsname{\reviewed{\text{--}}}
\expandafter\def\csname GW231102_052214_CWBPNSBH\endcsname{\reviewed{\ensuremath{<0.01}}}
\expandafter\def\csname GW231102_071736_CWBPNSBH\endcsname{\reviewed{\ensuremath{<0.01}}}
\expandafter\def\csname GW231102_232433_CWBPNSBH\endcsname{\reviewed{\text{--}}}
\expandafter\def\csname GW231104_133418_CWBPNSBH\endcsname{\reviewed{\text{--}}}
\expandafter\def\csname GW231108_125142_CWBPNSBH\endcsname{\reviewed{\ensuremath{<0.01}}}
\expandafter\def\csname GW231110_040320_CWBPNSBH\endcsname{\reviewed{\text{--}}}
\expandafter\def\csname GW231113_062050_CWBPNSBH\endcsname{\reviewed{\text{--}}}
\expandafter\def\csname GW231113_112825_CWBPNSBH\endcsname{\reviewed{\text{--}}}
\expandafter\def\csname GW231113_122623_CWBPNSBH\endcsname{\reviewed{\text{--}}}
\expandafter\def\csname GW231113_150041_CWBPNSBH\endcsname{\reviewed{\ensuremath{<0.01}}}
\expandafter\def\csname GW231113_200417_CWBPNSBH\endcsname{\reviewed{\text{--}}}
\expandafter\def\csname GW231114_043211_CWBPNSBH\endcsname{\reviewed{\text{--}}}
\expandafter\def\csname GW231118_005626_CWBPNSBH\endcsname{\reviewed{\text{--}}}
\expandafter\def\csname GW231118_071402_CWBPNSBH\endcsname{\reviewed{\ensuremath{<0.01}}}
\expandafter\def\csname GW231118_090602_CWBPNSBH\endcsname{\reviewed{\text{--}}}
\expandafter\def\csname GW231119_075248_CWBPNSBH\endcsname{\reviewed{\ensuremath{<0.01}}}
\expandafter\def\csname GW231120_022103_CWBPNSBH\endcsname{\reviewed{\text{--}}}
\expandafter\def\csname GW231123_135430_CWBPNSBH\endcsname{\reviewed{\ensuremath{<0.01}}}
\expandafter\def\csname GW231126_010928_CWBPNSBH\endcsname{\reviewed{\ensuremath{<0.01}}}
\expandafter\def\csname GW231127_061546_CWBPNSBH\endcsname{\reviewed{\text{--}}}
\expandafter\def\csname GW231127_165300_CWBPNSBH\endcsname{\reviewed{\ensuremath{<0.01}}}
\expandafter\def\csname GW231129_081745_CWBPNSBH\endcsname{\reviewed{\ensuremath{<0.01}}}
\expandafter\def\csname GW231204_090648_CWBPNSBH\endcsname{\reviewed{\text{--}}}
\expandafter\def\csname GW231206_010629_CWBPNSBH\endcsname{\reviewed{\ensuremath{<0.01}}}
\expandafter\def\csname GW231206_233134_CWBPNSBH\endcsname{\reviewed{\ensuremath{<0.01}}}
\expandafter\def\csname GW231206_233901_CWBPNSBH\endcsname{\reviewed{\ensuremath{<0.01}}}
\expandafter\def\csname GW231213_111417_CWBPNSBH\endcsname{\reviewed{\ensuremath{<0.01}}}
\expandafter\def\csname GW231220_173406_CWBPNSBH\endcsname{\reviewed{\ensuremath{<0.01}}}
\expandafter\def\csname GW231221_135041_CWBPNSBH\endcsname{\reviewed{\ensuremath{<0.01}}}
\expandafter\def\csname GW231223_032836_CWBPNSBH\endcsname{\reviewed{\ensuremath{<0.01}}}
\expandafter\def\csname GW231223_075055_CWBPNSBH\endcsname{\reviewed{\text{--}}}
\expandafter\def\csname GW231223_202619_CWBPNSBH\endcsname{\reviewed{\text{--}}}
\expandafter\def\csname GW231224_024321_CWBPNSBH\endcsname{\reviewed{\text{--}}}
\expandafter\def\csname GW231226_101520_CWBPNSBH\endcsname{\reviewed{\ensuremath{<0.01}}}
\expandafter\def\csname GW231230_170116_CWBPNSBH\endcsname{\reviewed{\ensuremath{<0.01}}}
\expandafter\def\csname GW231231_120147_CWBPNSBH\endcsname{\reviewed{\ensuremath{<0.01}}}
\expandafter\def\csname GW231231_154016_CWBPNSBH\endcsname{\reviewed{\text{--}}}
\expandafter\def\csname GW240104_164932_CWBPNSBH\endcsname{\reviewed{\text{--}}}
\expandafter\def\csname GW240105_151143_CWBPNSBH\endcsname{\reviewed{\text{--}}}
\expandafter\def\csname GW240107_013215_CWBPNSBH\endcsname{\reviewed{\ensuremath{<0.01}}}
\expandafter\def\csname GW240109_050431_CWBPNSBH\endcsname{\reviewed{\text{--}}}

\expandafter\def\csname GW230517_044807_GSTLALPTERRES\endcsname{\reviewed{0.37991213752329356}}
\expandafter\def\csname GW230518_125908_GSTLALPTERRES\endcsname{\reviewed{4.462243187883774e-17}}
\expandafter\def\csname GW230528_145129_GSTLALPTERRES\endcsname{\reviewed{0.49818646183024196}}
\expandafter\def\csname GW230529_181500_GSTLALPTERRES\endcsname{\reviewed{0.06813885244650124}}
\expandafter\def\csname GW230531_141100_GSTLALPTERRES\endcsname{\reviewed{\text{--}}}
\expandafter\def\csname GW230601_224134_GSTLALPTERRES\endcsname{\reviewed{1.415257559893545e-10}}
\expandafter\def\csname GW230603_174756_GSTLALPTERRES\endcsname{\reviewed{\text{--}}}
\expandafter\def\csname GW230605_065343_GSTLALPTERRES\endcsname{\reviewed{5.448619116731584e-06}}
\expandafter\def\csname GW230606_004305_GSTLALPTERRES\endcsname{\reviewed{0.0002004525696122606}}
\expandafter\def\csname GW230606_024545_GSTLALPTERRES\endcsname{\reviewed{0.9699817722701413}}
\expandafter\def\csname GW230606_065320_GSTLALPTERRES\endcsname{\reviewed{0.36359408439705493}}
\expandafter\def\csname GW230608_205047_GSTLALPTERRES\endcsname{\reviewed{0.00018194996258916714}}
\expandafter\def\csname GW230609_010824_GSTLALPTERRES\endcsname{\reviewed{0.17827378756811119}}
\expandafter\def\csname GW230609_064958_GSTLALPTERRES\endcsname{\reviewed{2.6643951336687845e-05}}
\expandafter\def\csname GW230610_061439_GSTLALPTERRES\endcsname{\reviewed{0.4712544329312471}}
\expandafter\def\csname GW230615_160825_GSTLALPTERRES\endcsname{\reviewed{0.24245121463152355}}
\expandafter\def\csname GW230618_102550_GSTLALPTERRES\endcsname{\reviewed{0.9204866419648363}}
\expandafter\def\csname GW230624_113103_GSTLALPTERRES\endcsname{\reviewed{3.321806072888635e-05}}
\expandafter\def\csname GW230624_214944_GSTLALPTERRES\endcsname{\reviewed{0.9780738382162455}}
\expandafter\def\csname GW230625_211655_GSTLALPTERRES\endcsname{\reviewed{0.7300886722164892}}
\expandafter\def\csname GW230627_015337_GSTLALPTERRES\endcsname{\reviewed{2.9594381894731096e-38}}
\expandafter\def\csname GW230628_231200_GSTLALPTERRES\endcsname{\reviewed{2.1983453962567663e-23}}
\expandafter\def\csname GW230630_070659_GSTLALPTERRES\endcsname{\reviewed{0.042049209732248766}}
\expandafter\def\csname GW230630_125806_GSTLALPTERRES\endcsname{\reviewed{0.023816357637232832}}
\expandafter\def\csname GW230630_234532_GSTLALPTERRES\endcsname{\reviewed{0.003350261575813737}}
\expandafter\def\csname GW230702_162025_GSTLALPTERRES\endcsname{\reviewed{0.9813379664919037}}
\expandafter\def\csname GW230702_185453_GSTLALPTERRES\endcsname{\reviewed{1.4593011799825653e-06}}
\expandafter\def\csname GW230704_021211_GSTLALPTERRES\endcsname{\reviewed{0.0195128195893046}}
\expandafter\def\csname GW230704_212616_GSTLALPTERRES\endcsname{\reviewed{0.43191291988255437}}
\expandafter\def\csname GW230706_104333_GSTLALPTERRES\endcsname{\reviewed{0.02185596840003633}}
\expandafter\def\csname GW230707_124047_GSTLALPTERRES\endcsname{\reviewed{0.00037351274460564114}}
\expandafter\def\csname GW230708_053705_GSTLALPTERRES\endcsname{\reviewed{0.1609308981948241}}
\expandafter\def\csname GW230708_071859_GSTLALPTERRES\endcsname{\reviewed{0.10945647309064482}}
\expandafter\def\csname GW230708_230935_GSTLALPTERRES\endcsname{\reviewed{0.0004975198129723306}}
\expandafter\def\csname GW230709_063445_GSTLALPTERRES\endcsname{\reviewed{0.7198601542338475}}
\expandafter\def\csname GW230709_122727_GSTLALPTERRES\endcsname{\reviewed{0.015613742419088084}}
\expandafter\def\csname GW230712_090405_GSTLALPTERRES\endcsname{\reviewed{0.8570020906942792}}
\expandafter\def\csname GW230717_102139_GSTLALPTERRES\endcsname{\reviewed{0.8875911940017958}}
\expandafter\def\csname GW230721_222634_GSTLALPTERRES\endcsname{\reviewed{\text{--}}}
\expandafter\def\csname GW230723_084820_GSTLALPTERRES\endcsname{\reviewed{\text{--}}}
\expandafter\def\csname GW230723_101834_GSTLALPTERRES\endcsname{\reviewed{0.0007042980053600764}}
\expandafter\def\csname GW230726_002940_GSTLALPTERRES\endcsname{\reviewed{2.0284239987624173e-06}}
\expandafter\def\csname GW230728_083628_GSTLALPTERRES\endcsname{\reviewed{0.10910050408339202}}
\expandafter\def\csname GW230729_082317_GSTLALPTERRES\endcsname{\reviewed{0.01713466820992464}}
\expandafter\def\csname GW230731_215307_GSTLALPTERRES\endcsname{\reviewed{1.3015420890600074e-14}}
\expandafter\def\csname GW230803_033412_GSTLALPTERRES\endcsname{\reviewed{0.18558802736689334}}
\expandafter\def\csname GW230805_034249_GSTLALPTERRES\endcsname{\reviewed{0.0008602636940855856}}
\expandafter\def\csname GW230806_204041_GSTLALPTERRES\endcsname{\reviewed{0.0004849884440155171}}
\expandafter\def\csname GW230807_205045_GSTLALPTERRES\endcsname{\reviewed{0.18418144466736458}}
\expandafter\def\csname GW230811_032116_GSTLALPTERRES\endcsname{\reviewed{7.934987402879834e-19}}
\expandafter\def\csname GW230814_061920_GSTLALPTERRES\endcsname{\reviewed{9.900108205166731e-05}}
\expandafter\def\csname GW230814_230901_GSTLALPTERRES\endcsname{\reviewed{8.323306396909431e-15}}
\expandafter\def\csname GW230817_212349_GSTLALPTERRES\endcsname{\reviewed{0.884824957115305}}
\expandafter\def\csname GW230819_171910_GSTLALPTERRES\endcsname{\reviewed{0.0016253627870308038}}
\expandafter\def\csname GW230820_212515_GSTLALPTERRES\endcsname{\reviewed{0.023056611898979864}}
\expandafter\def\csname GW230822_230337_GSTLALPTERRES\endcsname{\reviewed{0.10949262531269602}}
\expandafter\def\csname GW230823_142524_GSTLALPTERRES\endcsname{\reviewed{\text{--}}}
\expandafter\def\csname GW230824_033047_GSTLALPTERRES\endcsname{\reviewed{1.5846706458467922e-06}}
\expandafter\def\csname GW230824_135331_GSTLALPTERRES\endcsname{\reviewed{\text{--}}}
\expandafter\def\csname GW230825_041334_GSTLALPTERRES\endcsname{\reviewed{0.010045826131739361}}
\expandafter\def\csname GW230830_064744_GSTLALPTERRES\endcsname{\reviewed{0.2017483878057847}}
\expandafter\def\csname GW230831_015414_GSTLALPTERRES\endcsname{\reviewed{0.051957876937033735}}
\expandafter\def\csname GW230831_134621_GSTLALPTERRES\endcsname{\reviewed{0.7302226117266019}}
\expandafter\def\csname GW230902_122814_GSTLALPTERRES\endcsname{\reviewed{\text{--}}}
\expandafter\def\csname GW230902_150325_GSTLALPTERRES\endcsname{\reviewed{0.34867802206609616}}
\expandafter\def\csname GW230902_172430_GSTLALPTERRES\endcsname{\reviewed{0.9459646795740128}}
\expandafter\def\csname GW230902_224555_GSTLALPTERRES\endcsname{\reviewed{0.8327900763948135}}
\expandafter\def\csname GW230904_051013_GSTLALPTERRES\endcsname{\reviewed{8.9305374152017e-06}}
\expandafter\def\csname GW230904_152545_GSTLALPTERRES\endcsname{\reviewed{\text{--}}}
\expandafter\def\csname GW230911_195324_GSTLALPTERRES\endcsname{\reviewed{0.0017078926915675154}}
\expandafter\def\csname GW230914_111401_GSTLALPTERRES\endcsname{\reviewed{1.658614567388773e-23}}
\expandafter\def\csname GW230919_215712_GSTLALPTERRES\endcsname{\reviewed{3.721895685680019e-34}}
\expandafter\def\csname GW230920_064709_GSTLALPTERRES\endcsname{\reviewed{0.9996111547486816}}
\expandafter\def\csname GW230920_071124_GSTLALPTERRES\endcsname{\reviewed{1.6421733981639822e-06}}
\expandafter\def\csname GW230922_020344_GSTLALPTERRES\endcsname{\reviewed{1.1742025579378696e-15}}
\expandafter\def\csname GW230922_040658_GSTLALPTERRES\endcsname{\reviewed{4.655107449495536e-08}}
\expandafter\def\csname GW230924_124453_GSTLALPTERRES\endcsname{\reviewed{4.6867344466567987e-20}}
\expandafter\def\csname GW230925_143957_GSTLALPTERRES\endcsname{\reviewed{\text{--}}}
\expandafter\def\csname GW230927_043729_GSTLALPTERRES\endcsname{\reviewed{1.621843447830375e-08}}
\expandafter\def\csname GW230927_153832_GSTLALPTERRES\endcsname{\reviewed{1.129527010768192e-35}}
\expandafter\def\csname GW230928_215827_GSTLALPTERRES\endcsname{\reviewed{3.501387176728991e-06}}
\expandafter\def\csname GW230930_110730_GSTLALPTERRES\endcsname{\reviewed{0.016747453466820484}}
\expandafter\def\csname GW231001_140220_GSTLALPTERRES\endcsname{\reviewed{3.824340723111901e-06}}
\expandafter\def\csname GW231002_143916_GSTLALPTERRES\endcsname{\reviewed{0.82782304320335}}
\expandafter\def\csname GW231004_232346_GSTLALPTERRES\endcsname{\reviewed{0.31971844889877327}}
\expandafter\def\csname GW231005_021030_GSTLALPTERRES\endcsname{\reviewed{0.01632341874136021}}
\expandafter\def\csname GW231005_091549_GSTLALPTERRES\endcsname{\reviewed{0.004448515391880306}}
\expandafter\def\csname GW231005_144455_GSTLALPTERRES\endcsname{\reviewed{\text{--}}}
\expandafter\def\csname GW231007_134720_GSTLALPTERRES\endcsname{\reviewed{0.37444810572438963}}
\expandafter\def\csname GW231008_142521_GSTLALPTERRES\endcsname{\reviewed{0.00023154171270440999}}
\expandafter\def\csname GW231013_135504_GSTLALPTERRES\endcsname{\reviewed{\text{--}}}
\expandafter\def\csname GW231014_040532_GSTLALPTERRES\endcsname{\reviewed{0.020334921568524327}}
\expandafter\def\csname GW231018_233037_GSTLALPTERRES\endcsname{\reviewed{0.8875757198975874}}
\expandafter\def\csname GW231020_142947_GSTLALPTERRES\endcsname{\reviewed{3.512826940283134e-10}}
\expandafter\def\csname GW231024_023603_GSTLALPTERRES\endcsname{\reviewed{0.4885605664222728}}
\expandafter\def\csname GW231025_142306_GSTLALPTERRES\endcsname{\reviewed{0.28658293332469326}}
\expandafter\def\csname GW231026_130704_GSTLALPTERRES\endcsname{\reviewed{0.12047359506888355}}
\expandafter\def\csname GW231028_153006_GSTLALPTERRES\endcsname{\reviewed{7.937622002065604e-24}}
\expandafter\def\csname GW231029_111508_GSTLALPTERRES\endcsname{\reviewed{1.121143695273819e-05}}
\expandafter\def\csname GW231102_052214_GSTLALPTERRES\endcsname{\reviewed{\text{--}}}
\expandafter\def\csname GW231102_071736_GSTLALPTERRES\endcsname{\reviewed{9.785584975335095e-13}}
\expandafter\def\csname GW231102_232433_GSTLALPTERRES\endcsname{\reviewed{\text{--}}}
\expandafter\def\csname GW231104_133418_GSTLALPTERRES\endcsname{\reviewed{5.961026352972548e-10}}
\expandafter\def\csname GW231108_125142_GSTLALPTERRES\endcsname{\reviewed{6.78340330940745e-17}}
\expandafter\def\csname GW231110_040320_GSTLALPTERRES\endcsname{\reviewed{2.464617384723802e-11}}
\expandafter\def\csname GW231113_062050_GSTLALPTERRES\endcsname{\reviewed{0.2898663451636178}}
\expandafter\def\csname GW231113_112825_GSTLALPTERRES\endcsname{\reviewed{0.4874851463121593}}
\expandafter\def\csname GW231113_122623_GSTLALPTERRES\endcsname{\reviewed{0.06051957094826814}}
\expandafter\def\csname GW231113_150041_GSTLALPTERRES\endcsname{\reviewed{0.2596259320209189}}
\expandafter\def\csname GW231113_200417_GSTLALPTERRES\endcsname{\reviewed{0.00012305125945341513}}
\expandafter\def\csname GW231114_043211_GSTLALPTERRES\endcsname{\reviewed{2.514052746534395e-05}}
\expandafter\def\csname GW231118_005626_GSTLALPTERRES\endcsname{\reviewed{2.9703875837557507e-06}}
\expandafter\def\csname GW231118_071402_GSTLALPTERRES\endcsname{\reviewed{0.000622459088485631}}
\expandafter\def\csname GW231118_090602_GSTLALPTERRES\endcsname{\reviewed{2.565367476887103e-07}}
\expandafter\def\csname GW231119_075248_GSTLALPTERRES\endcsname{\reviewed{0.044299803984204016}}
\expandafter\def\csname GW231120_022103_GSTLALPTERRES\endcsname{\reviewed{0.22705334989365242}}
\expandafter\def\csname GW231123_135430_GSTLALPTERRES\endcsname{\reviewed{2.977299787795057e-08}}
\expandafter\def\csname GW231126_010928_GSTLALPTERRES\endcsname{\reviewed{0.3831106996936062}}
\expandafter\def\csname GW231127_061546_GSTLALPTERRES\endcsname{\reviewed{0.4462009890023184}}
\expandafter\def\csname GW231127_165300_GSTLALPTERRES\endcsname{\reviewed{0.0034224244688720856}}
\expandafter\def\csname GW231129_081745_GSTLALPTERRES\endcsname{\reviewed{0.02131723714421643}}
\expandafter\def\csname GW231204_090648_GSTLALPTERRES\endcsname{\reviewed{0.21616184131132088}}
\expandafter\def\csname GW231206_010629_GSTLALPTERRES\endcsname{\reviewed{0.7873650187543003}}
\expandafter\def\csname GW231206_233134_GSTLALPTERRES\endcsname{\reviewed{1.9069564968587313e-14}}
\expandafter\def\csname GW231206_233901_GSTLALPTERRES\endcsname{\reviewed{4.686803428895107e-37}}
\expandafter\def\csname GW231213_111417_GSTLALPTERRES\endcsname{\reviewed{6.790544886074275e-07}}
\expandafter\def\csname GW231220_173406_GSTLALPTERRES\endcsname{\reviewed{0.6897790049853812}}
\expandafter\def\csname GW231221_135041_GSTLALPTERRES\endcsname{\reviewed{0.38087568167657426}}
\expandafter\def\csname GW231223_032836_GSTLALPTERRES\endcsname{\reviewed{6.37310903678391e-05}}
\expandafter\def\csname GW231223_075055_GSTLALPTERRES\endcsname{\reviewed{0.40883265877197283}}
\expandafter\def\csname GW231223_202619_GSTLALPTERRES\endcsname{\reviewed{0.20167207482718166}}
\expandafter\def\csname GW231224_024321_GSTLALPTERRES\endcsname{\reviewed{3.0355185911440797e-16}}
\expandafter\def\csname GW231226_101520_GSTLALPTERRES\endcsname{\reviewed{5.183184469467546e-43}}
\expandafter\def\csname GW231230_170116_GSTLALPTERRES\endcsname{\reviewed{0.8128348632609499}}
\expandafter\def\csname GW231231_120147_GSTLALPTERRES\endcsname{\reviewed{0.791754977295089}}
\expandafter\def\csname GW231231_154016_GSTLALPTERRES\endcsname{\reviewed{1.1674234524761999e-08}}
\expandafter\def\csname GW240104_164932_GSTLALPTERRES\endcsname{\reviewed{1.5664448047460567e-10}}
\expandafter\def\csname GW240105_151143_GSTLALPTERRES\endcsname{\reviewed{\text{--}}}
\expandafter\def\csname GW240107_013215_GSTLALPTERRES\endcsname{\reviewed{0.022433848676232517}}
\expandafter\def\csname GW240109_050431_GSTLALPTERRES\endcsname{\reviewed{4.096413230509575e-05}}

\expandafter\def\csname GW230517_044807_GSTLALPASTRO\endcsname{\reviewed{0.62}}
\expandafter\def\csname GW230518_125908_GSTLALPASTRO\endcsname{\reviewed{\ensuremath{>0.99}}}
\expandafter\def\csname GW230528_145129_GSTLALPASTRO\endcsname{\reviewed{0.50}}
\expandafter\def\csname GW230529_181500_GSTLALPASTRO\endcsname{\reviewed{0.93}}
\expandafter\def\csname GW230531_141100_GSTLALPASTRO\endcsname{\reviewed{\text{--}}}
\expandafter\def\csname GW230601_224134_GSTLALPASTRO\endcsname{\reviewed{\ensuremath{>0.99}}}
\expandafter\def\csname GW230603_174756_GSTLALPASTRO\endcsname{\reviewed{\text{--}}}
\expandafter\def\csname GW230605_065343_GSTLALPASTRO\endcsname{\reviewed{\ensuremath{>0.99}}}
\expandafter\def\csname GW230606_004305_GSTLALPASTRO\endcsname{\reviewed{\ensuremath{>0.99}}}
\expandafter\def\csname GW230606_024545_GSTLALPASTRO\endcsname{\reviewed{0.03}}
\expandafter\def\csname GW230606_065320_GSTLALPASTRO\endcsname{\reviewed{0.64}}
\expandafter\def\csname GW230608_205047_GSTLALPASTRO\endcsname{\reviewed{\ensuremath{>0.99}}}
\expandafter\def\csname GW230609_010824_GSTLALPASTRO\endcsname{\reviewed{0.82}}
\expandafter\def\csname GW230609_064958_GSTLALPASTRO\endcsname{\reviewed{\ensuremath{>0.99}}}
\expandafter\def\csname GW230610_061439_GSTLALPASTRO\endcsname{\reviewed{0.53}}
\expandafter\def\csname GW230615_160825_GSTLALPASTRO\endcsname{\reviewed{0.76}}
\expandafter\def\csname GW230618_102550_GSTLALPASTRO\endcsname{\reviewed{0.08}}
\expandafter\def\csname GW230624_113103_GSTLALPASTRO\endcsname{\reviewed{\ensuremath{>0.99}}}
\expandafter\def\csname GW230624_214944_GSTLALPASTRO\endcsname{\reviewed{0.02}}
\expandafter\def\csname GW230625_211655_GSTLALPASTRO\endcsname{\reviewed{0.27}}
\expandafter\def\csname GW230627_015337_GSTLALPASTRO\endcsname{\reviewed{\ensuremath{>0.99}}}
\expandafter\def\csname GW230628_231200_GSTLALPASTRO\endcsname{\reviewed{\ensuremath{>0.99}}}
\expandafter\def\csname GW230630_070659_GSTLALPASTRO\endcsname{\reviewed{0.96}}
\expandafter\def\csname GW230630_125806_GSTLALPASTRO\endcsname{\reviewed{0.98}}
\expandafter\def\csname GW230630_234532_GSTLALPASTRO\endcsname{\reviewed{\ensuremath{>0.99}}}
\expandafter\def\csname GW230702_162025_GSTLALPASTRO\endcsname{\reviewed{0.02}}
\expandafter\def\csname GW230702_185453_GSTLALPASTRO\endcsname{\reviewed{\ensuremath{>0.99}}}
\expandafter\def\csname GW230704_021211_GSTLALPASTRO\endcsname{\reviewed{0.98}}
\expandafter\def\csname GW230704_212616_GSTLALPASTRO\endcsname{\reviewed{0.57}}
\expandafter\def\csname GW230706_104333_GSTLALPASTRO\endcsname{\reviewed{0.98}}
\expandafter\def\csname GW230707_124047_GSTLALPASTRO\endcsname{\reviewed{\ensuremath{>0.99}}}
\expandafter\def\csname GW230708_053705_GSTLALPASTRO\endcsname{\reviewed{0.84}}
\expandafter\def\csname GW230708_071859_GSTLALPASTRO\endcsname{\reviewed{0.89}}
\expandafter\def\csname GW230708_230935_GSTLALPASTRO\endcsname{\reviewed{\ensuremath{>0.99}}}
\expandafter\def\csname GW230709_063445_GSTLALPASTRO\endcsname{\reviewed{0.28}}
\expandafter\def\csname GW230709_122727_GSTLALPASTRO\endcsname{\reviewed{0.98}}
\expandafter\def\csname GW230712_090405_GSTLALPASTRO\endcsname{\reviewed{0.14}}
\expandafter\def\csname GW230717_102139_GSTLALPASTRO\endcsname{\reviewed{0.11}}
\expandafter\def\csname GW230721_222634_GSTLALPASTRO\endcsname{\reviewed{\text{--}}}
\expandafter\def\csname GW230723_084820_GSTLALPASTRO\endcsname{\reviewed{\text{--}}}
\expandafter\def\csname GW230723_101834_GSTLALPASTRO\endcsname{\reviewed{\ensuremath{>0.99}}}
\expandafter\def\csname GW230726_002940_GSTLALPASTRO\endcsname{\reviewed{\ensuremath{>0.99}}}
\expandafter\def\csname GW230728_083628_GSTLALPASTRO\endcsname{\reviewed{0.89}}
\expandafter\def\csname GW230729_082317_GSTLALPASTRO\endcsname{\reviewed{0.98}}
\expandafter\def\csname GW230731_215307_GSTLALPASTRO\endcsname{\reviewed{\ensuremath{>0.99}}}
\expandafter\def\csname GW230803_033412_GSTLALPASTRO\endcsname{\reviewed{0.81}}
\expandafter\def\csname GW230805_034249_GSTLALPASTRO\endcsname{\reviewed{\ensuremath{>0.99}}}
\expandafter\def\csname GW230806_204041_GSTLALPASTRO\endcsname{\reviewed{\ensuremath{>0.99}}}
\expandafter\def\csname GW230807_205045_GSTLALPASTRO\endcsname{\reviewed{0.82}}
\expandafter\def\csname GW230811_032116_GSTLALPASTRO\endcsname{\reviewed{\ensuremath{>0.99}}}
\expandafter\def\csname GW230814_061920_GSTLALPASTRO\endcsname{\reviewed{\ensuremath{>0.99}}}
\expandafter\def\csname GW230814_230901_GSTLALPASTRO\endcsname{\reviewed{\ensuremath{>0.99}}}
\expandafter\def\csname GW230817_212349_GSTLALPASTRO\endcsname{\reviewed{0.12}}
\expandafter\def\csname GW230819_171910_GSTLALPASTRO\endcsname{\reviewed{\ensuremath{>0.99}}}
\expandafter\def\csname GW230820_212515_GSTLALPASTRO\endcsname{\reviewed{0.98}}
\expandafter\def\csname GW230822_230337_GSTLALPASTRO\endcsname{\reviewed{0.89}}
\expandafter\def\csname GW230823_142524_GSTLALPASTRO\endcsname{\reviewed{\text{--}}}
\expandafter\def\csname GW230824_033047_GSTLALPASTRO\endcsname{\reviewed{\ensuremath{>0.99}}}
\expandafter\def\csname GW230824_135331_GSTLALPASTRO\endcsname{\reviewed{\text{--}}}
\expandafter\def\csname GW230825_041334_GSTLALPASTRO\endcsname{\reviewed{0.99}}
\expandafter\def\csname GW230830_064744_GSTLALPASTRO\endcsname{\reviewed{0.80}}
\expandafter\def\csname GW230831_015414_GSTLALPASTRO\endcsname{\reviewed{0.95}}
\expandafter\def\csname GW230831_134621_GSTLALPASTRO\endcsname{\reviewed{0.27}}
\expandafter\def\csname GW230902_122814_GSTLALPASTRO\endcsname{\reviewed{\text{--}}}
\expandafter\def\csname GW230902_150325_GSTLALPASTRO\endcsname{\reviewed{0.65}}
\expandafter\def\csname GW230902_172430_GSTLALPASTRO\endcsname{\reviewed{0.05}}
\expandafter\def\csname GW230902_224555_GSTLALPASTRO\endcsname{\reviewed{0.17}}
\expandafter\def\csname GW230904_051013_GSTLALPASTRO\endcsname{\reviewed{\ensuremath{>0.99}}}
\expandafter\def\csname GW230904_152545_GSTLALPASTRO\endcsname{\reviewed{\text{--}}}
\expandafter\def\csname GW230911_195324_GSTLALPASTRO\endcsname{\reviewed{\ensuremath{>0.99}}}
\expandafter\def\csname GW230914_111401_GSTLALPASTRO\endcsname{\reviewed{\ensuremath{>0.99}}}
\expandafter\def\csname GW230919_215712_GSTLALPASTRO\endcsname{\reviewed{\ensuremath{>0.99}}}
\expandafter\def\csname GW230920_064709_GSTLALPASTRO\endcsname{\reviewed{\ensuremath{<0.01}}}
\expandafter\def\csname GW230920_071124_GSTLALPASTRO\endcsname{\reviewed{\ensuremath{>0.99}}}
\expandafter\def\csname GW230922_020344_GSTLALPASTRO\endcsname{\reviewed{\ensuremath{>0.99}}}
\expandafter\def\csname GW230922_040658_GSTLALPASTRO\endcsname{\reviewed{\ensuremath{>0.99}}}
\expandafter\def\csname GW230924_124453_GSTLALPASTRO\endcsname{\reviewed{\ensuremath{>0.99}}}
\expandafter\def\csname GW230925_143957_GSTLALPASTRO\endcsname{\reviewed{\text{--}}}
\expandafter\def\csname GW230927_043729_GSTLALPASTRO\endcsname{\reviewed{\ensuremath{>0.99}}}
\expandafter\def\csname GW230927_153832_GSTLALPASTRO\endcsname{\reviewed{\ensuremath{>0.99}}}
\expandafter\def\csname GW230928_215827_GSTLALPASTRO\endcsname{\reviewed{\ensuremath{>0.99}}}
\expandafter\def\csname GW230930_110730_GSTLALPASTRO\endcsname{\reviewed{0.98}}
\expandafter\def\csname GW231001_140220_GSTLALPASTRO\endcsname{\reviewed{\ensuremath{>0.99}}}
\expandafter\def\csname GW231002_143916_GSTLALPASTRO\endcsname{\reviewed{0.17}}
\expandafter\def\csname GW231004_232346_GSTLALPASTRO\endcsname{\reviewed{0.68}}
\expandafter\def\csname GW231005_021030_GSTLALPASTRO\endcsname{\reviewed{0.98}}
\expandafter\def\csname GW231005_091549_GSTLALPASTRO\endcsname{\reviewed{\ensuremath{>0.99}}}
\expandafter\def\csname GW231005_144455_GSTLALPASTRO\endcsname{\reviewed{\text{--}}}
\expandafter\def\csname GW231007_134720_GSTLALPASTRO\endcsname{\reviewed{0.63}}
\expandafter\def\csname GW231008_142521_GSTLALPASTRO\endcsname{\reviewed{\ensuremath{>0.99}}}
\expandafter\def\csname GW231013_135504_GSTLALPASTRO\endcsname{\reviewed{\text{--}}}
\expandafter\def\csname GW231014_040532_GSTLALPASTRO\endcsname{\reviewed{0.98}}
\expandafter\def\csname GW231018_233037_GSTLALPASTRO\endcsname{\reviewed{0.11}}
\expandafter\def\csname GW231020_142947_GSTLALPASTRO\endcsname{\reviewed{\ensuremath{>0.99}}}
\expandafter\def\csname GW231024_023603_GSTLALPASTRO\endcsname{\reviewed{0.51}}
\expandafter\def\csname GW231025_142306_GSTLALPASTRO\endcsname{\reviewed{0.71}}
\expandafter\def\csname GW231026_130704_GSTLALPASTRO\endcsname{\reviewed{0.88}}
\expandafter\def\csname GW231028_153006_GSTLALPASTRO\endcsname{\reviewed{\ensuremath{>0.99}}}
\expandafter\def\csname GW231029_111508_GSTLALPASTRO\endcsname{\reviewed{\ensuremath{>0.99}}}
\expandafter\def\csname GW231102_052214_GSTLALPASTRO\endcsname{\reviewed{\text{--}}}
\expandafter\def\csname GW231102_071736_GSTLALPASTRO\endcsname{\reviewed{\ensuremath{>0.99}}}
\expandafter\def\csname GW231102_232433_GSTLALPASTRO\endcsname{\reviewed{\text{--}}}
\expandafter\def\csname GW231104_133418_GSTLALPASTRO\endcsname{\reviewed{\ensuremath{>0.99}}}
\expandafter\def\csname GW231108_125142_GSTLALPASTRO\endcsname{\reviewed{\ensuremath{>0.99}}}
\expandafter\def\csname GW231110_040320_GSTLALPASTRO\endcsname{\reviewed{\ensuremath{>0.99}}}
\expandafter\def\csname GW231113_062050_GSTLALPASTRO\endcsname{\reviewed{0.71}}
\expandafter\def\csname GW231113_112825_GSTLALPASTRO\endcsname{\reviewed{0.51}}
\expandafter\def\csname GW231113_122623_GSTLALPASTRO\endcsname{\reviewed{0.94}}
\expandafter\def\csname GW231113_150041_GSTLALPASTRO\endcsname{\reviewed{0.74}}
\expandafter\def\csname GW231113_200417_GSTLALPASTRO\endcsname{\reviewed{\ensuremath{>0.99}}}
\expandafter\def\csname GW231114_043211_GSTLALPASTRO\endcsname{\reviewed{\ensuremath{>0.99}}}
\expandafter\def\csname GW231118_005626_GSTLALPASTRO\endcsname{\reviewed{\ensuremath{>0.99}}}
\expandafter\def\csname GW231118_071402_GSTLALPASTRO\endcsname{\reviewed{\ensuremath{>0.99}}}
\expandafter\def\csname GW231118_090602_GSTLALPASTRO\endcsname{\reviewed{\ensuremath{>0.99}}}
\expandafter\def\csname GW231119_075248_GSTLALPASTRO\endcsname{\reviewed{0.96}}
\expandafter\def\csname GW231120_022103_GSTLALPASTRO\endcsname{\reviewed{0.77}}
\expandafter\def\csname GW231123_135430_GSTLALPASTRO\endcsname{\reviewed{\ensuremath{>0.99}}}
\expandafter\def\csname GW231126_010928_GSTLALPASTRO\endcsname{\reviewed{0.62}}
\expandafter\def\csname GW231127_061546_GSTLALPASTRO\endcsname{\reviewed{0.55}}
\expandafter\def\csname GW231127_165300_GSTLALPASTRO\endcsname{\reviewed{\ensuremath{>0.99}}}
\expandafter\def\csname GW231129_081745_GSTLALPASTRO\endcsname{\reviewed{0.98}}
\expandafter\def\csname GW231204_090648_GSTLALPASTRO\endcsname{\reviewed{0.78}}
\expandafter\def\csname GW231206_010629_GSTLALPASTRO\endcsname{\reviewed{0.21}}
\expandafter\def\csname GW231206_233134_GSTLALPASTRO\endcsname{\reviewed{\ensuremath{>0.99}}}
\expandafter\def\csname GW231206_233901_GSTLALPASTRO\endcsname{\reviewed{\ensuremath{>0.99}}}
\expandafter\def\csname GW231213_111417_GSTLALPASTRO\endcsname{\reviewed{\ensuremath{>0.99}}}
\expandafter\def\csname GW231220_173406_GSTLALPASTRO\endcsname{\reviewed{0.31}}
\expandafter\def\csname GW231221_135041_GSTLALPASTRO\endcsname{\reviewed{0.62}}
\expandafter\def\csname GW231223_032836_GSTLALPASTRO\endcsname{\reviewed{\ensuremath{>0.99}}}
\expandafter\def\csname GW231223_075055_GSTLALPASTRO\endcsname{\reviewed{0.59}}
\expandafter\def\csname GW231223_202619_GSTLALPASTRO\endcsname{\reviewed{0.80}}
\expandafter\def\csname GW231224_024321_GSTLALPASTRO\endcsname{\reviewed{\ensuremath{>0.99}}}
\expandafter\def\csname GW231226_101520_GSTLALPASTRO\endcsname{\reviewed{\ensuremath{>0.99}}}
\expandafter\def\csname GW231230_170116_GSTLALPASTRO\endcsname{\reviewed{0.19}}
\expandafter\def\csname GW231231_120147_GSTLALPASTRO\endcsname{\reviewed{0.21}}
\expandafter\def\csname GW231231_154016_GSTLALPASTRO\endcsname{\reviewed{\ensuremath{>0.99}}}
\expandafter\def\csname GW240104_164932_GSTLALPASTRO\endcsname{\reviewed{\ensuremath{>0.99}}}
\expandafter\def\csname GW240105_151143_GSTLALPASTRO\endcsname{\reviewed{\text{--}}}
\expandafter\def\csname GW240107_013215_GSTLALPASTRO\endcsname{\reviewed{0.98}}
\expandafter\def\csname GW240109_050431_GSTLALPASTRO\endcsname{\reviewed{\ensuremath{>0.99}}}

\expandafter\def\csname GW230517_044807_GSTLALMEETSPASTROTHRESH\endcsname{\reviewed{}}
\expandafter\def\csname GW230518_125908_GSTLALMEETSPASTROTHRESH\endcsname{\reviewed{}}
\expandafter\def\csname GW230528_145129_GSTLALMEETSPASTROTHRESH\endcsname{\reviewed{}}
\expandafter\def\csname GW230529_181500_GSTLALMEETSPASTROTHRESH\endcsname{\reviewed{}}
\expandafter\def\csname GW230531_141100_GSTLALMEETSPASTROTHRESH\endcsname{\reviewed{}}
\expandafter\def\csname GW230601_224134_GSTLALMEETSPASTROTHRESH\endcsname{\reviewed{}}
\expandafter\def\csname GW230603_174756_GSTLALMEETSPASTROTHRESH\endcsname{\reviewed{}}
\expandafter\def\csname GW230605_065343_GSTLALMEETSPASTROTHRESH\endcsname{\reviewed{}}
\expandafter\def\csname GW230606_004305_GSTLALMEETSPASTROTHRESH\endcsname{\reviewed{}}
\expandafter\def\csname GW230606_024545_GSTLALMEETSPASTROTHRESH\endcsname{\reviewed{\it }}
\expandafter\def\csname GW230606_065320_GSTLALMEETSPASTROTHRESH\endcsname{\reviewed{}}
\expandafter\def\csname GW230608_205047_GSTLALMEETSPASTROTHRESH\endcsname{\reviewed{}}
\expandafter\def\csname GW230609_010824_GSTLALMEETSPASTROTHRESH\endcsname{\reviewed{}}
\expandafter\def\csname GW230609_064958_GSTLALMEETSPASTROTHRESH\endcsname{\reviewed{}}
\expandafter\def\csname GW230610_061439_GSTLALMEETSPASTROTHRESH\endcsname{\reviewed{}}
\expandafter\def\csname GW230615_160825_GSTLALMEETSPASTROTHRESH\endcsname{\reviewed{}}
\expandafter\def\csname GW230618_102550_GSTLALMEETSPASTROTHRESH\endcsname{\reviewed{\it }}
\expandafter\def\csname GW230624_113103_GSTLALMEETSPASTROTHRESH\endcsname{\reviewed{}}
\expandafter\def\csname GW230624_214944_GSTLALMEETSPASTROTHRESH\endcsname{\reviewed{\it }}
\expandafter\def\csname GW230625_211655_GSTLALMEETSPASTROTHRESH\endcsname{\reviewed{\it }}
\expandafter\def\csname GW230627_015337_GSTLALMEETSPASTROTHRESH\endcsname{\reviewed{}}
\expandafter\def\csname GW230628_231200_GSTLALMEETSPASTROTHRESH\endcsname{\reviewed{}}
\expandafter\def\csname GW230630_070659_GSTLALMEETSPASTROTHRESH\endcsname{\reviewed{}}
\expandafter\def\csname GW230630_125806_GSTLALMEETSPASTROTHRESH\endcsname{\reviewed{}}
\expandafter\def\csname GW230630_234532_GSTLALMEETSPASTROTHRESH\endcsname{\reviewed{}}
\expandafter\def\csname GW230702_162025_GSTLALMEETSPASTROTHRESH\endcsname{\reviewed{\it }}
\expandafter\def\csname GW230702_185453_GSTLALMEETSPASTROTHRESH\endcsname{\reviewed{}}
\expandafter\def\csname GW230704_021211_GSTLALMEETSPASTROTHRESH\endcsname{\reviewed{}}
\expandafter\def\csname GW230704_212616_GSTLALMEETSPASTROTHRESH\endcsname{\reviewed{}}
\expandafter\def\csname GW230706_104333_GSTLALMEETSPASTROTHRESH\endcsname{\reviewed{}}
\expandafter\def\csname GW230707_124047_GSTLALMEETSPASTROTHRESH\endcsname{\reviewed{}}
\expandafter\def\csname GW230708_053705_GSTLALMEETSPASTROTHRESH\endcsname{\reviewed{}}
\expandafter\def\csname GW230708_071859_GSTLALMEETSPASTROTHRESH\endcsname{\reviewed{}}
\expandafter\def\csname GW230708_230935_GSTLALMEETSPASTROTHRESH\endcsname{\reviewed{}}
\expandafter\def\csname GW230709_063445_GSTLALMEETSPASTROTHRESH\endcsname{\reviewed{\it }}
\expandafter\def\csname GW230709_122727_GSTLALMEETSPASTROTHRESH\endcsname{\reviewed{}}
\expandafter\def\csname GW230712_090405_GSTLALMEETSPASTROTHRESH\endcsname{\reviewed{\it }}
\expandafter\def\csname GW230717_102139_GSTLALMEETSPASTROTHRESH\endcsname{\reviewed{\it }}
\expandafter\def\csname GW230721_222634_GSTLALMEETSPASTROTHRESH\endcsname{\reviewed{}}
\expandafter\def\csname GW230723_084820_GSTLALMEETSPASTROTHRESH\endcsname{\reviewed{}}
\expandafter\def\csname GW230723_101834_GSTLALMEETSPASTROTHRESH\endcsname{\reviewed{}}
\expandafter\def\csname GW230726_002940_GSTLALMEETSPASTROTHRESH\endcsname{\reviewed{}}
\expandafter\def\csname GW230728_083628_GSTLALMEETSPASTROTHRESH\endcsname{\reviewed{}}
\expandafter\def\csname GW230729_082317_GSTLALMEETSPASTROTHRESH\endcsname{\reviewed{}}
\expandafter\def\csname GW230731_215307_GSTLALMEETSPASTROTHRESH\endcsname{\reviewed{}}
\expandafter\def\csname GW230803_033412_GSTLALMEETSPASTROTHRESH\endcsname{\reviewed{}}
\expandafter\def\csname GW230805_034249_GSTLALMEETSPASTROTHRESH\endcsname{\reviewed{}}
\expandafter\def\csname GW230806_204041_GSTLALMEETSPASTROTHRESH\endcsname{\reviewed{}}
\expandafter\def\csname GW230807_205045_GSTLALMEETSPASTROTHRESH\endcsname{\reviewed{}}
\expandafter\def\csname GW230811_032116_GSTLALMEETSPASTROTHRESH\endcsname{\reviewed{}}
\expandafter\def\csname GW230814_061920_GSTLALMEETSPASTROTHRESH\endcsname{\reviewed{}}
\expandafter\def\csname GW230814_230901_GSTLALMEETSPASTROTHRESH\endcsname{\reviewed{}}
\expandafter\def\csname GW230817_212349_GSTLALMEETSPASTROTHRESH\endcsname{\reviewed{\it }}
\expandafter\def\csname GW230819_171910_GSTLALMEETSPASTROTHRESH\endcsname{\reviewed{}}
\expandafter\def\csname GW230820_212515_GSTLALMEETSPASTROTHRESH\endcsname{\reviewed{}}
\expandafter\def\csname GW230822_230337_GSTLALMEETSPASTROTHRESH\endcsname{\reviewed{}}
\expandafter\def\csname GW230823_142524_GSTLALMEETSPASTROTHRESH\endcsname{\reviewed{}}
\expandafter\def\csname GW230824_033047_GSTLALMEETSPASTROTHRESH\endcsname{\reviewed{}}
\expandafter\def\csname GW230824_135331_GSTLALMEETSPASTROTHRESH\endcsname{\reviewed{}}
\expandafter\def\csname GW230825_041334_GSTLALMEETSPASTROTHRESH\endcsname{\reviewed{}}
\expandafter\def\csname GW230830_064744_GSTLALMEETSPASTROTHRESH\endcsname{\reviewed{}}
\expandafter\def\csname GW230831_015414_GSTLALMEETSPASTROTHRESH\endcsname{\reviewed{}}
\expandafter\def\csname GW230831_134621_GSTLALMEETSPASTROTHRESH\endcsname{\reviewed{\it }}
\expandafter\def\csname GW230902_122814_GSTLALMEETSPASTROTHRESH\endcsname{\reviewed{}}
\expandafter\def\csname GW230902_150325_GSTLALMEETSPASTROTHRESH\endcsname{\reviewed{}}
\expandafter\def\csname GW230902_172430_GSTLALMEETSPASTROTHRESH\endcsname{\reviewed{\it }}
\expandafter\def\csname GW230902_224555_GSTLALMEETSPASTROTHRESH\endcsname{\reviewed{\it }}
\expandafter\def\csname GW230904_051013_GSTLALMEETSPASTROTHRESH\endcsname{\reviewed{}}
\expandafter\def\csname GW230904_152545_GSTLALMEETSPASTROTHRESH\endcsname{\reviewed{}}
\expandafter\def\csname GW230911_195324_GSTLALMEETSPASTROTHRESH\endcsname{\reviewed{}}
\expandafter\def\csname GW230914_111401_GSTLALMEETSPASTROTHRESH\endcsname{\reviewed{}}
\expandafter\def\csname GW230919_215712_GSTLALMEETSPASTROTHRESH\endcsname{\reviewed{}}
\expandafter\def\csname GW230920_064709_GSTLALMEETSPASTROTHRESH\endcsname{\reviewed{\it }}
\expandafter\def\csname GW230920_071124_GSTLALMEETSPASTROTHRESH\endcsname{\reviewed{}}
\expandafter\def\csname GW230922_020344_GSTLALMEETSPASTROTHRESH\endcsname{\reviewed{}}
\expandafter\def\csname GW230922_040658_GSTLALMEETSPASTROTHRESH\endcsname{\reviewed{}}
\expandafter\def\csname GW230924_124453_GSTLALMEETSPASTROTHRESH\endcsname{\reviewed{}}
\expandafter\def\csname GW230925_143957_GSTLALMEETSPASTROTHRESH\endcsname{\reviewed{}}
\expandafter\def\csname GW230927_043729_GSTLALMEETSPASTROTHRESH\endcsname{\reviewed{}}
\expandafter\def\csname GW230927_153832_GSTLALMEETSPASTROTHRESH\endcsname{\reviewed{}}
\expandafter\def\csname GW230928_215827_GSTLALMEETSPASTROTHRESH\endcsname{\reviewed{}}
\expandafter\def\csname GW230930_110730_GSTLALMEETSPASTROTHRESH\endcsname{\reviewed{}}
\expandafter\def\csname GW231001_140220_GSTLALMEETSPASTROTHRESH\endcsname{\reviewed{}}
\expandafter\def\csname GW231002_143916_GSTLALMEETSPASTROTHRESH\endcsname{\reviewed{\it }}
\expandafter\def\csname GW231004_232346_GSTLALMEETSPASTROTHRESH\endcsname{\reviewed{}}
\expandafter\def\csname GW231005_021030_GSTLALMEETSPASTROTHRESH\endcsname{\reviewed{}}
\expandafter\def\csname GW231005_091549_GSTLALMEETSPASTROTHRESH\endcsname{\reviewed{}}
\expandafter\def\csname GW231005_144455_GSTLALMEETSPASTROTHRESH\endcsname{\reviewed{}}
\expandafter\def\csname GW231007_134720_GSTLALMEETSPASTROTHRESH\endcsname{\reviewed{}}
\expandafter\def\csname GW231008_142521_GSTLALMEETSPASTROTHRESH\endcsname{\reviewed{}}
\expandafter\def\csname GW231013_135504_GSTLALMEETSPASTROTHRESH\endcsname{\reviewed{}}
\expandafter\def\csname GW231014_040532_GSTLALMEETSPASTROTHRESH\endcsname{\reviewed{}}
\expandafter\def\csname GW231018_233037_GSTLALMEETSPASTROTHRESH\endcsname{\reviewed{\it }}
\expandafter\def\csname GW231020_142947_GSTLALMEETSPASTROTHRESH\endcsname{\reviewed{}}
\expandafter\def\csname GW231024_023603_GSTLALMEETSPASTROTHRESH\endcsname{\reviewed{}}
\expandafter\def\csname GW231025_142306_GSTLALMEETSPASTROTHRESH\endcsname{\reviewed{}}
\expandafter\def\csname GW231026_130704_GSTLALMEETSPASTROTHRESH\endcsname{\reviewed{}}
\expandafter\def\csname GW231028_153006_GSTLALMEETSPASTROTHRESH\endcsname{\reviewed{}}
\expandafter\def\csname GW231029_111508_GSTLALMEETSPASTROTHRESH\endcsname{\reviewed{}}
\expandafter\def\csname GW231102_052214_GSTLALMEETSPASTROTHRESH\endcsname{\reviewed{}}
\expandafter\def\csname GW231102_071736_GSTLALMEETSPASTROTHRESH\endcsname{\reviewed{}}
\expandafter\def\csname GW231102_232433_GSTLALMEETSPASTROTHRESH\endcsname{\reviewed{}}
\expandafter\def\csname GW231104_133418_GSTLALMEETSPASTROTHRESH\endcsname{\reviewed{}}
\expandafter\def\csname GW231108_125142_GSTLALMEETSPASTROTHRESH\endcsname{\reviewed{}}
\expandafter\def\csname GW231110_040320_GSTLALMEETSPASTROTHRESH\endcsname{\reviewed{}}
\expandafter\def\csname GW231113_062050_GSTLALMEETSPASTROTHRESH\endcsname{\reviewed{}}
\expandafter\def\csname GW231113_112825_GSTLALMEETSPASTROTHRESH\endcsname{\reviewed{}}
\expandafter\def\csname GW231113_122623_GSTLALMEETSPASTROTHRESH\endcsname{\reviewed{}}
\expandafter\def\csname GW231113_150041_GSTLALMEETSPASTROTHRESH\endcsname{\reviewed{}}
\expandafter\def\csname GW231113_200417_GSTLALMEETSPASTROTHRESH\endcsname{\reviewed{}}
\expandafter\def\csname GW231114_043211_GSTLALMEETSPASTROTHRESH\endcsname{\reviewed{}}
\expandafter\def\csname GW231118_005626_GSTLALMEETSPASTROTHRESH\endcsname{\reviewed{}}
\expandafter\def\csname GW231118_071402_GSTLALMEETSPASTROTHRESH\endcsname{\reviewed{}}
\expandafter\def\csname GW231118_090602_GSTLALMEETSPASTROTHRESH\endcsname{\reviewed{}}
\expandafter\def\csname GW231119_075248_GSTLALMEETSPASTROTHRESH\endcsname{\reviewed{}}
\expandafter\def\csname GW231120_022103_GSTLALMEETSPASTROTHRESH\endcsname{\reviewed{}}
\expandafter\def\csname GW231123_135430_GSTLALMEETSPASTROTHRESH\endcsname{\reviewed{}}
\expandafter\def\csname GW231126_010928_GSTLALMEETSPASTROTHRESH\endcsname{\reviewed{}}
\expandafter\def\csname GW231127_061546_GSTLALMEETSPASTROTHRESH\endcsname{\reviewed{}}
\expandafter\def\csname GW231127_165300_GSTLALMEETSPASTROTHRESH\endcsname{\reviewed{}}
\expandafter\def\csname GW231129_081745_GSTLALMEETSPASTROTHRESH\endcsname{\reviewed{}}
\expandafter\def\csname GW231204_090648_GSTLALMEETSPASTROTHRESH\endcsname{\reviewed{}}
\expandafter\def\csname GW231206_010629_GSTLALMEETSPASTROTHRESH\endcsname{\reviewed{\it }}
\expandafter\def\csname GW231206_233134_GSTLALMEETSPASTROTHRESH\endcsname{\reviewed{}}
\expandafter\def\csname GW231206_233901_GSTLALMEETSPASTROTHRESH\endcsname{\reviewed{}}
\expandafter\def\csname GW231213_111417_GSTLALMEETSPASTROTHRESH\endcsname{\reviewed{}}
\expandafter\def\csname GW231220_173406_GSTLALMEETSPASTROTHRESH\endcsname{\reviewed{\it }}
\expandafter\def\csname GW231221_135041_GSTLALMEETSPASTROTHRESH\endcsname{\reviewed{}}
\expandafter\def\csname GW231223_032836_GSTLALMEETSPASTROTHRESH\endcsname{\reviewed{}}
\expandafter\def\csname GW231223_075055_GSTLALMEETSPASTROTHRESH\endcsname{\reviewed{}}
\expandafter\def\csname GW231223_202619_GSTLALMEETSPASTROTHRESH\endcsname{\reviewed{}}
\expandafter\def\csname GW231224_024321_GSTLALMEETSPASTROTHRESH\endcsname{\reviewed{}}
\expandafter\def\csname GW231226_101520_GSTLALMEETSPASTROTHRESH\endcsname{\reviewed{}}
\expandafter\def\csname GW231230_170116_GSTLALMEETSPASTROTHRESH\endcsname{\reviewed{\it }}
\expandafter\def\csname GW231231_120147_GSTLALMEETSPASTROTHRESH\endcsname{\reviewed{\it }}
\expandafter\def\csname GW231231_154016_GSTLALMEETSPASTROTHRESH\endcsname{\reviewed{}}
\expandafter\def\csname GW240104_164932_GSTLALMEETSPASTROTHRESH\endcsname{\reviewed{}}
\expandafter\def\csname GW240105_151143_GSTLALMEETSPASTROTHRESH\endcsname{\reviewed{}}
\expandafter\def\csname GW240107_013215_GSTLALMEETSPASTROTHRESH\endcsname{\reviewed{}}
\expandafter\def\csname GW240109_050431_GSTLALMEETSPASTROTHRESH\endcsname{\reviewed{}}

\expandafter\def\csname GW230517_044807_GSTLALPBBH\endcsname{\reviewed{0.62}}
\expandafter\def\csname GW230518_125908_GSTLALPBBH\endcsname{\reviewed{0.69}}
\expandafter\def\csname GW230528_145129_GSTLALPBBH\endcsname{\reviewed{0.50}}
\expandafter\def\csname GW230529_181500_GSTLALPBBH\endcsname{\reviewed{\ensuremath{<0.01}}}
\expandafter\def\csname GW230531_141100_GSTLALPBBH\endcsname{\reviewed{\text{--}}}
\expandafter\def\csname GW230601_224134_GSTLALPBBH\endcsname{\reviewed{\ensuremath{>0.99}}}
\expandafter\def\csname GW230603_174756_GSTLALPBBH\endcsname{\reviewed{\text{--}}}
\expandafter\def\csname GW230605_065343_GSTLALPBBH\endcsname{\reviewed{\ensuremath{>0.99}}}
\expandafter\def\csname GW230606_004305_GSTLALPBBH\endcsname{\reviewed{\ensuremath{>0.99}}}
\expandafter\def\csname GW230606_024545_GSTLALPBBH\endcsname{\reviewed{0.03}}
\expandafter\def\csname GW230606_065320_GSTLALPBBH\endcsname{\reviewed{0.64}}
\expandafter\def\csname GW230608_205047_GSTLALPBBH\endcsname{\reviewed{\ensuremath{>0.99}}}
\expandafter\def\csname GW230609_010824_GSTLALPBBH\endcsname{\reviewed{0.82}}
\expandafter\def\csname GW230609_064958_GSTLALPBBH\endcsname{\reviewed{\ensuremath{>0.99}}}
\expandafter\def\csname GW230610_061439_GSTLALPBBH\endcsname{\reviewed{0.53}}
\expandafter\def\csname GW230615_160825_GSTLALPBBH\endcsname{\reviewed{0.76}}
\expandafter\def\csname GW230618_102550_GSTLALPBBH\endcsname{\reviewed{0.08}}
\expandafter\def\csname GW230624_113103_GSTLALPBBH\endcsname{\reviewed{\ensuremath{>0.99}}}
\expandafter\def\csname GW230624_214944_GSTLALPBBH\endcsname{\reviewed{0.02}}
\expandafter\def\csname GW230625_211655_GSTLALPBBH\endcsname{\reviewed{0.27}}
\expandafter\def\csname GW230627_015337_GSTLALPBBH\endcsname{\reviewed{\ensuremath{>0.99}}}
\expandafter\def\csname GW230628_231200_GSTLALPBBH\endcsname{\reviewed{\ensuremath{>0.99}}}
\expandafter\def\csname GW230630_070659_GSTLALPBBH\endcsname{\reviewed{0.96}}
\expandafter\def\csname GW230630_125806_GSTLALPBBH\endcsname{\reviewed{0.98}}
\expandafter\def\csname GW230630_234532_GSTLALPBBH\endcsname{\reviewed{\ensuremath{>0.99}}}
\expandafter\def\csname GW230702_162025_GSTLALPBBH\endcsname{\reviewed{0.02}}
\expandafter\def\csname GW230702_185453_GSTLALPBBH\endcsname{\reviewed{\ensuremath{>0.99}}}
\expandafter\def\csname GW230704_021211_GSTLALPBBH\endcsname{\reviewed{0.98}}
\expandafter\def\csname GW230704_212616_GSTLALPBBH\endcsname{\reviewed{0.57}}
\expandafter\def\csname GW230706_104333_GSTLALPBBH\endcsname{\reviewed{0.98}}
\expandafter\def\csname GW230707_124047_GSTLALPBBH\endcsname{\reviewed{\ensuremath{>0.99}}}
\expandafter\def\csname GW230708_053705_GSTLALPBBH\endcsname{\reviewed{0.84}}
\expandafter\def\csname GW230708_071859_GSTLALPBBH\endcsname{\reviewed{0.89}}
\expandafter\def\csname GW230708_230935_GSTLALPBBH\endcsname{\reviewed{\ensuremath{>0.99}}}
\expandafter\def\csname GW230709_063445_GSTLALPBBH\endcsname{\reviewed{0.28}}
\expandafter\def\csname GW230709_122727_GSTLALPBBH\endcsname{\reviewed{0.98}}
\expandafter\def\csname GW230712_090405_GSTLALPBBH\endcsname{\reviewed{0.14}}
\expandafter\def\csname GW230717_102139_GSTLALPBBH\endcsname{\reviewed{0.11}}
\expandafter\def\csname GW230721_222634_GSTLALPBBH\endcsname{\reviewed{\text{--}}}
\expandafter\def\csname GW230723_084820_GSTLALPBBH\endcsname{\reviewed{\text{--}}}
\expandafter\def\csname GW230723_101834_GSTLALPBBH\endcsname{\reviewed{\ensuremath{>0.99}}}
\expandafter\def\csname GW230726_002940_GSTLALPBBH\endcsname{\reviewed{\ensuremath{>0.99}}}
\expandafter\def\csname GW230728_083628_GSTLALPBBH\endcsname{\reviewed{0.89}}
\expandafter\def\csname GW230729_082317_GSTLALPBBH\endcsname{\reviewed{0.98}}
\expandafter\def\csname GW230731_215307_GSTLALPBBH\endcsname{\reviewed{\ensuremath{>0.99}}}
\expandafter\def\csname GW230803_033412_GSTLALPBBH\endcsname{\reviewed{0.81}}
\expandafter\def\csname GW230805_034249_GSTLALPBBH\endcsname{\reviewed{\ensuremath{>0.99}}}
\expandafter\def\csname GW230806_204041_GSTLALPBBH\endcsname{\reviewed{\ensuremath{>0.99}}}
\expandafter\def\csname GW230807_205045_GSTLALPBBH\endcsname{\reviewed{0.82}}
\expandafter\def\csname GW230811_032116_GSTLALPBBH\endcsname{\reviewed{\ensuremath{>0.99}}}
\expandafter\def\csname GW230814_061920_GSTLALPBBH\endcsname{\reviewed{\ensuremath{>0.99}}}
\expandafter\def\csname GW230814_230901_GSTLALPBBH\endcsname{\reviewed{\ensuremath{>0.99}}}
\expandafter\def\csname GW230817_212349_GSTLALPBBH\endcsname{\reviewed{0.12}}
\expandafter\def\csname GW230819_171910_GSTLALPBBH\endcsname{\reviewed{\ensuremath{>0.99}}}
\expandafter\def\csname GW230820_212515_GSTLALPBBH\endcsname{\reviewed{0.98}}
\expandafter\def\csname GW230822_230337_GSTLALPBBH\endcsname{\reviewed{0.89}}
\expandafter\def\csname GW230823_142524_GSTLALPBBH\endcsname{\reviewed{\text{--}}}
\expandafter\def\csname GW230824_033047_GSTLALPBBH\endcsname{\reviewed{\ensuremath{>0.99}}}
\expandafter\def\csname GW230824_135331_GSTLALPBBH\endcsname{\reviewed{\text{--}}}
\expandafter\def\csname GW230825_041334_GSTLALPBBH\endcsname{\reviewed{0.99}}
\expandafter\def\csname GW230830_064744_GSTLALPBBH\endcsname{\reviewed{0.80}}
\expandafter\def\csname GW230831_015414_GSTLALPBBH\endcsname{\reviewed{0.95}}
\expandafter\def\csname GW230831_134621_GSTLALPBBH\endcsname{\reviewed{0.27}}
\expandafter\def\csname GW230902_122814_GSTLALPBBH\endcsname{\reviewed{\text{--}}}
\expandafter\def\csname GW230902_150325_GSTLALPBBH\endcsname{\reviewed{0.65}}
\expandafter\def\csname GW230902_172430_GSTLALPBBH\endcsname{\reviewed{0.05}}
\expandafter\def\csname GW230902_224555_GSTLALPBBH\endcsname{\reviewed{0.17}}
\expandafter\def\csname GW230904_051013_GSTLALPBBH\endcsname{\reviewed{\ensuremath{>0.99}}}
\expandafter\def\csname GW230904_152545_GSTLALPBBH\endcsname{\reviewed{\text{--}}}
\expandafter\def\csname GW230911_195324_GSTLALPBBH\endcsname{\reviewed{\ensuremath{>0.99}}}
\expandafter\def\csname GW230914_111401_GSTLALPBBH\endcsname{\reviewed{\ensuremath{>0.99}}}
\expandafter\def\csname GW230919_215712_GSTLALPBBH\endcsname{\reviewed{\ensuremath{>0.99}}}
\expandafter\def\csname GW230920_064709_GSTLALPBBH\endcsname{\reviewed{\ensuremath{<0.01}}}
\expandafter\def\csname GW230920_071124_GSTLALPBBH\endcsname{\reviewed{\ensuremath{>0.99}}}
\expandafter\def\csname GW230922_020344_GSTLALPBBH\endcsname{\reviewed{\ensuremath{>0.99}}}
\expandafter\def\csname GW230922_040658_GSTLALPBBH\endcsname{\reviewed{\ensuremath{>0.99}}}
\expandafter\def\csname GW230924_124453_GSTLALPBBH\endcsname{\reviewed{\ensuremath{>0.99}}}
\expandafter\def\csname GW230925_143957_GSTLALPBBH\endcsname{\reviewed{\text{--}}}
\expandafter\def\csname GW230927_043729_GSTLALPBBH\endcsname{\reviewed{\ensuremath{>0.99}}}
\expandafter\def\csname GW230927_153832_GSTLALPBBH\endcsname{\reviewed{\ensuremath{>0.99}}}
\expandafter\def\csname GW230928_215827_GSTLALPBBH\endcsname{\reviewed{\ensuremath{>0.99}}}
\expandafter\def\csname GW230930_110730_GSTLALPBBH\endcsname{\reviewed{0.98}}
\expandafter\def\csname GW231001_140220_GSTLALPBBH\endcsname{\reviewed{\ensuremath{>0.99}}}
\expandafter\def\csname GW231002_143916_GSTLALPBBH\endcsname{\reviewed{0.17}}
\expandafter\def\csname GW231004_232346_GSTLALPBBH\endcsname{\reviewed{0.68}}
\expandafter\def\csname GW231005_021030_GSTLALPBBH\endcsname{\reviewed{0.98}}
\expandafter\def\csname GW231005_091549_GSTLALPBBH\endcsname{\reviewed{\ensuremath{>0.99}}}
\expandafter\def\csname GW231005_144455_GSTLALPBBH\endcsname{\reviewed{\text{--}}}
\expandafter\def\csname GW231007_134720_GSTLALPBBH\endcsname{\reviewed{0.63}}
\expandafter\def\csname GW231008_142521_GSTLALPBBH\endcsname{\reviewed{\ensuremath{>0.99}}}
\expandafter\def\csname GW231013_135504_GSTLALPBBH\endcsname{\reviewed{\text{--}}}
\expandafter\def\csname GW231014_040532_GSTLALPBBH\endcsname{\reviewed{0.98}}
\expandafter\def\csname GW231018_233037_GSTLALPBBH\endcsname{\reviewed{0.11}}
\expandafter\def\csname GW231020_142947_GSTLALPBBH\endcsname{\reviewed{\ensuremath{>0.99}}}
\expandafter\def\csname GW231024_023603_GSTLALPBBH\endcsname{\reviewed{0.51}}
\expandafter\def\csname GW231025_142306_GSTLALPBBH\endcsname{\reviewed{0.71}}
\expandafter\def\csname GW231026_130704_GSTLALPBBH\endcsname{\reviewed{0.88}}
\expandafter\def\csname GW231028_153006_GSTLALPBBH\endcsname{\reviewed{\ensuremath{>0.99}}}
\expandafter\def\csname GW231029_111508_GSTLALPBBH\endcsname{\reviewed{\ensuremath{>0.99}}}
\expandafter\def\csname GW231102_052214_GSTLALPBBH\endcsname{\reviewed{\text{--}}}
\expandafter\def\csname GW231102_071736_GSTLALPBBH\endcsname{\reviewed{\ensuremath{>0.99}}}
\expandafter\def\csname GW231102_232433_GSTLALPBBH\endcsname{\reviewed{\text{--}}}
\expandafter\def\csname GW231104_133418_GSTLALPBBH\endcsname{\reviewed{\ensuremath{>0.99}}}
\expandafter\def\csname GW231108_125142_GSTLALPBBH\endcsname{\reviewed{\ensuremath{>0.99}}}
\expandafter\def\csname GW231110_040320_GSTLALPBBH\endcsname{\reviewed{\ensuremath{>0.99}}}
\expandafter\def\csname GW231113_062050_GSTLALPBBH\endcsname{\reviewed{0.71}}
\expandafter\def\csname GW231113_112825_GSTLALPBBH\endcsname{\reviewed{0.51}}
\expandafter\def\csname GW231113_122623_GSTLALPBBH\endcsname{\reviewed{0.94}}
\expandafter\def\csname GW231113_150041_GSTLALPBBH\endcsname{\reviewed{0.74}}
\expandafter\def\csname GW231113_200417_GSTLALPBBH\endcsname{\reviewed{\ensuremath{>0.99}}}
\expandafter\def\csname GW231114_043211_GSTLALPBBH\endcsname{\reviewed{\ensuremath{>0.99}}}
\expandafter\def\csname GW231118_005626_GSTLALPBBH\endcsname{\reviewed{\ensuremath{>0.99}}}
\expandafter\def\csname GW231118_071402_GSTLALPBBH\endcsname{\reviewed{\ensuremath{>0.99}}}
\expandafter\def\csname GW231118_090602_GSTLALPBBH\endcsname{\reviewed{\ensuremath{>0.99}}}
\expandafter\def\csname GW231119_075248_GSTLALPBBH\endcsname{\reviewed{0.96}}
\expandafter\def\csname GW231120_022103_GSTLALPBBH\endcsname{\reviewed{0.77}}
\expandafter\def\csname GW231123_135430_GSTLALPBBH\endcsname{\reviewed{\ensuremath{>0.99}}}
\expandafter\def\csname GW231126_010928_GSTLALPBBH\endcsname{\reviewed{0.62}}
\expandafter\def\csname GW231127_061546_GSTLALPBBH\endcsname{\reviewed{0.55}}
\expandafter\def\csname GW231127_165300_GSTLALPBBH\endcsname{\reviewed{\ensuremath{>0.99}}}
\expandafter\def\csname GW231129_081745_GSTLALPBBH\endcsname{\reviewed{0.98}}
\expandafter\def\csname GW231204_090648_GSTLALPBBH\endcsname{\reviewed{0.78}}
\expandafter\def\csname GW231206_010629_GSTLALPBBH\endcsname{\reviewed{0.21}}
\expandafter\def\csname GW231206_233134_GSTLALPBBH\endcsname{\reviewed{\ensuremath{>0.99}}}
\expandafter\def\csname GW231206_233901_GSTLALPBBH\endcsname{\reviewed{\ensuremath{>0.99}}}
\expandafter\def\csname GW231213_111417_GSTLALPBBH\endcsname{\reviewed{\ensuremath{>0.99}}}
\expandafter\def\csname GW231220_173406_GSTLALPBBH\endcsname{\reviewed{0.31}}
\expandafter\def\csname GW231221_135041_GSTLALPBBH\endcsname{\reviewed{0.62}}
\expandafter\def\csname GW231223_032836_GSTLALPBBH\endcsname{\reviewed{\ensuremath{>0.99}}}
\expandafter\def\csname GW231223_075055_GSTLALPBBH\endcsname{\reviewed{0.59}}
\expandafter\def\csname GW231223_202619_GSTLALPBBH\endcsname{\reviewed{0.80}}
\expandafter\def\csname GW231224_024321_GSTLALPBBH\endcsname{\reviewed{\ensuremath{>0.99}}}
\expandafter\def\csname GW231226_101520_GSTLALPBBH\endcsname{\reviewed{\ensuremath{>0.99}}}
\expandafter\def\csname GW231230_170116_GSTLALPBBH\endcsname{\reviewed{0.19}}
\expandafter\def\csname GW231231_120147_GSTLALPBBH\endcsname{\reviewed{0.21}}
\expandafter\def\csname GW231231_154016_GSTLALPBBH\endcsname{\reviewed{\ensuremath{>0.99}}}
\expandafter\def\csname GW240104_164932_GSTLALPBBH\endcsname{\reviewed{\ensuremath{>0.99}}}
\expandafter\def\csname GW240105_151143_GSTLALPBBH\endcsname{\reviewed{\text{--}}}
\expandafter\def\csname GW240107_013215_GSTLALPBBH\endcsname{\reviewed{0.98}}
\expandafter\def\csname GW240109_050431_GSTLALPBBH\endcsname{\reviewed{\ensuremath{>0.99}}}

\expandafter\def\csname GW230517_044807_GSTLALPBNS\endcsname{\reviewed{\ensuremath{<0.01}}}
\expandafter\def\csname GW230518_125908_GSTLALPBNS\endcsname{\reviewed{\ensuremath{<0.01}}}
\expandafter\def\csname GW230528_145129_GSTLALPBNS\endcsname{\reviewed{\ensuremath{<0.01}}}
\expandafter\def\csname GW230529_181500_GSTLALPBNS\endcsname{\reviewed{\ensuremath{<0.01}}}
\expandafter\def\csname GW230531_141100_GSTLALPBNS\endcsname{\reviewed{\text{--}}}
\expandafter\def\csname GW230601_224134_GSTLALPBNS\endcsname{\reviewed{\ensuremath{<0.01}}}
\expandafter\def\csname GW230603_174756_GSTLALPBNS\endcsname{\reviewed{\text{--}}}
\expandafter\def\csname GW230605_065343_GSTLALPBNS\endcsname{\reviewed{\ensuremath{<0.01}}}
\expandafter\def\csname GW230606_004305_GSTLALPBNS\endcsname{\reviewed{\ensuremath{<0.01}}}
\expandafter\def\csname GW230606_024545_GSTLALPBNS\endcsname{\reviewed{\ensuremath{<0.01}}}
\expandafter\def\csname GW230606_065320_GSTLALPBNS\endcsname{\reviewed{\ensuremath{<0.01}}}
\expandafter\def\csname GW230608_205047_GSTLALPBNS\endcsname{\reviewed{\ensuremath{<0.01}}}
\expandafter\def\csname GW230609_010824_GSTLALPBNS\endcsname{\reviewed{\ensuremath{<0.01}}}
\expandafter\def\csname GW230609_064958_GSTLALPBNS\endcsname{\reviewed{\ensuremath{<0.01}}}
\expandafter\def\csname GW230610_061439_GSTLALPBNS\endcsname{\reviewed{\ensuremath{<0.01}}}
\expandafter\def\csname GW230615_160825_GSTLALPBNS\endcsname{\reviewed{\ensuremath{<0.01}}}
\expandafter\def\csname GW230618_102550_GSTLALPBNS\endcsname{\reviewed{\ensuremath{<0.01}}}
\expandafter\def\csname GW230624_113103_GSTLALPBNS\endcsname{\reviewed{\ensuremath{<0.01}}}
\expandafter\def\csname GW230624_214944_GSTLALPBNS\endcsname{\reviewed{\ensuremath{<0.01}}}
\expandafter\def\csname GW230625_211655_GSTLALPBNS\endcsname{\reviewed{\ensuremath{<0.01}}}
\expandafter\def\csname GW230627_015337_GSTLALPBNS\endcsname{\reviewed{\ensuremath{<0.01}}}
\expandafter\def\csname GW230628_231200_GSTLALPBNS\endcsname{\reviewed{\ensuremath{<0.01}}}
\expandafter\def\csname GW230630_070659_GSTLALPBNS\endcsname{\reviewed{\ensuremath{<0.01}}}
\expandafter\def\csname GW230630_125806_GSTLALPBNS\endcsname{\reviewed{\ensuremath{<0.01}}}
\expandafter\def\csname GW230630_234532_GSTLALPBNS\endcsname{\reviewed{\ensuremath{<0.01}}}
\expandafter\def\csname GW230702_162025_GSTLALPBNS\endcsname{\reviewed{\ensuremath{<0.01}}}
\expandafter\def\csname GW230702_185453_GSTLALPBNS\endcsname{\reviewed{\ensuremath{<0.01}}}
\expandafter\def\csname GW230704_021211_GSTLALPBNS\endcsname{\reviewed{\ensuremath{<0.01}}}
\expandafter\def\csname GW230704_212616_GSTLALPBNS\endcsname{\reviewed{\ensuremath{<0.01}}}
\expandafter\def\csname GW230706_104333_GSTLALPBNS\endcsname{\reviewed{\ensuremath{<0.01}}}
\expandafter\def\csname GW230707_124047_GSTLALPBNS\endcsname{\reviewed{\ensuremath{<0.01}}}
\expandafter\def\csname GW230708_053705_GSTLALPBNS\endcsname{\reviewed{\ensuremath{<0.01}}}
\expandafter\def\csname GW230708_071859_GSTLALPBNS\endcsname{\reviewed{\ensuremath{<0.01}}}
\expandafter\def\csname GW230708_230935_GSTLALPBNS\endcsname{\reviewed{\ensuremath{<0.01}}}
\expandafter\def\csname GW230709_063445_GSTLALPBNS\endcsname{\reviewed{\ensuremath{<0.01}}}
\expandafter\def\csname GW230709_122727_GSTLALPBNS\endcsname{\reviewed{\ensuremath{<0.01}}}
\expandafter\def\csname GW230712_090405_GSTLALPBNS\endcsname{\reviewed{\ensuremath{<0.01}}}
\expandafter\def\csname GW230717_102139_GSTLALPBNS\endcsname{\reviewed{\ensuremath{<0.01}}}
\expandafter\def\csname GW230721_222634_GSTLALPBNS\endcsname{\reviewed{\text{--}}}
\expandafter\def\csname GW230723_084820_GSTLALPBNS\endcsname{\reviewed{\text{--}}}
\expandafter\def\csname GW230723_101834_GSTLALPBNS\endcsname{\reviewed{\ensuremath{<0.01}}}
\expandafter\def\csname GW230726_002940_GSTLALPBNS\endcsname{\reviewed{\ensuremath{<0.01}}}
\expandafter\def\csname GW230728_083628_GSTLALPBNS\endcsname{\reviewed{\ensuremath{<0.01}}}
\expandafter\def\csname GW230729_082317_GSTLALPBNS\endcsname{\reviewed{\ensuremath{<0.01}}}
\expandafter\def\csname GW230731_215307_GSTLALPBNS\endcsname{\reviewed{\ensuremath{<0.01}}}
\expandafter\def\csname GW230803_033412_GSTLALPBNS\endcsname{\reviewed{\ensuremath{<0.01}}}
\expandafter\def\csname GW230805_034249_GSTLALPBNS\endcsname{\reviewed{\ensuremath{<0.01}}}
\expandafter\def\csname GW230806_204041_GSTLALPBNS\endcsname{\reviewed{\ensuremath{<0.01}}}
\expandafter\def\csname GW230807_205045_GSTLALPBNS\endcsname{\reviewed{\ensuremath{<0.01}}}
\expandafter\def\csname GW230811_032116_GSTLALPBNS\endcsname{\reviewed{\ensuremath{<0.01}}}
\expandafter\def\csname GW230814_061920_GSTLALPBNS\endcsname{\reviewed{\ensuremath{<0.01}}}
\expandafter\def\csname GW230814_230901_GSTLALPBNS\endcsname{\reviewed{\ensuremath{<0.01}}}
\expandafter\def\csname GW230817_212349_GSTLALPBNS\endcsname{\reviewed{\ensuremath{<0.01}}}
\expandafter\def\csname GW230819_171910_GSTLALPBNS\endcsname{\reviewed{\ensuremath{<0.01}}}
\expandafter\def\csname GW230820_212515_GSTLALPBNS\endcsname{\reviewed{\ensuremath{<0.01}}}
\expandafter\def\csname GW230822_230337_GSTLALPBNS\endcsname{\reviewed{\ensuremath{<0.01}}}
\expandafter\def\csname GW230823_142524_GSTLALPBNS\endcsname{\reviewed{\text{--}}}
\expandafter\def\csname GW230824_033047_GSTLALPBNS\endcsname{\reviewed{\ensuremath{<0.01}}}
\expandafter\def\csname GW230824_135331_GSTLALPBNS\endcsname{\reviewed{\text{--}}}
\expandafter\def\csname GW230825_041334_GSTLALPBNS\endcsname{\reviewed{\ensuremath{<0.01}}}
\expandafter\def\csname GW230830_064744_GSTLALPBNS\endcsname{\reviewed{\ensuremath{<0.01}}}
\expandafter\def\csname GW230831_015414_GSTLALPBNS\endcsname{\reviewed{\ensuremath{<0.01}}}
\expandafter\def\csname GW230831_134621_GSTLALPBNS\endcsname{\reviewed{\ensuremath{<0.01}}}
\expandafter\def\csname GW230902_122814_GSTLALPBNS\endcsname{\reviewed{\text{--}}}
\expandafter\def\csname GW230902_150325_GSTLALPBNS\endcsname{\reviewed{\ensuremath{<0.01}}}
\expandafter\def\csname GW230902_172430_GSTLALPBNS\endcsname{\reviewed{\ensuremath{<0.01}}}
\expandafter\def\csname GW230902_224555_GSTLALPBNS\endcsname{\reviewed{\ensuremath{<0.01}}}
\expandafter\def\csname GW230904_051013_GSTLALPBNS\endcsname{\reviewed{\ensuremath{<0.01}}}
\expandafter\def\csname GW230904_152545_GSTLALPBNS\endcsname{\reviewed{\text{--}}}
\expandafter\def\csname GW230911_195324_GSTLALPBNS\endcsname{\reviewed{\ensuremath{<0.01}}}
\expandafter\def\csname GW230914_111401_GSTLALPBNS\endcsname{\reviewed{\ensuremath{<0.01}}}
\expandafter\def\csname GW230919_215712_GSTLALPBNS\endcsname{\reviewed{\ensuremath{<0.01}}}
\expandafter\def\csname GW230920_064709_GSTLALPBNS\endcsname{\reviewed{\ensuremath{<0.01}}}
\expandafter\def\csname GW230920_071124_GSTLALPBNS\endcsname{\reviewed{\ensuremath{<0.01}}}
\expandafter\def\csname GW230922_020344_GSTLALPBNS\endcsname{\reviewed{\ensuremath{<0.01}}}
\expandafter\def\csname GW230922_040658_GSTLALPBNS\endcsname{\reviewed{\ensuremath{<0.01}}}
\expandafter\def\csname GW230924_124453_GSTLALPBNS\endcsname{\reviewed{\ensuremath{<0.01}}}
\expandafter\def\csname GW230925_143957_GSTLALPBNS\endcsname{\reviewed{\text{--}}}
\expandafter\def\csname GW230927_043729_GSTLALPBNS\endcsname{\reviewed{\ensuremath{<0.01}}}
\expandafter\def\csname GW230927_153832_GSTLALPBNS\endcsname{\reviewed{\ensuremath{<0.01}}}
\expandafter\def\csname GW230928_215827_GSTLALPBNS\endcsname{\reviewed{\ensuremath{<0.01}}}
\expandafter\def\csname GW230930_110730_GSTLALPBNS\endcsname{\reviewed{\ensuremath{<0.01}}}
\expandafter\def\csname GW231001_140220_GSTLALPBNS\endcsname{\reviewed{\ensuremath{<0.01}}}
\expandafter\def\csname GW231002_143916_GSTLALPBNS\endcsname{\reviewed{\ensuremath{<0.01}}}
\expandafter\def\csname GW231004_232346_GSTLALPBNS\endcsname{\reviewed{\ensuremath{<0.01}}}
\expandafter\def\csname GW231005_021030_GSTLALPBNS\endcsname{\reviewed{\ensuremath{<0.01}}}
\expandafter\def\csname GW231005_091549_GSTLALPBNS\endcsname{\reviewed{\ensuremath{<0.01}}}
\expandafter\def\csname GW231005_144455_GSTLALPBNS\endcsname{\reviewed{\text{--}}}
\expandafter\def\csname GW231007_134720_GSTLALPBNS\endcsname{\reviewed{\ensuremath{<0.01}}}
\expandafter\def\csname GW231008_142521_GSTLALPBNS\endcsname{\reviewed{\ensuremath{<0.01}}}
\expandafter\def\csname GW231013_135504_GSTLALPBNS\endcsname{\reviewed{\text{--}}}
\expandafter\def\csname GW231014_040532_GSTLALPBNS\endcsname{\reviewed{\ensuremath{<0.01}}}
\expandafter\def\csname GW231018_233037_GSTLALPBNS\endcsname{\reviewed{\ensuremath{<0.01}}}
\expandafter\def\csname GW231020_142947_GSTLALPBNS\endcsname{\reviewed{\ensuremath{<0.01}}}
\expandafter\def\csname GW231024_023603_GSTLALPBNS\endcsname{\reviewed{\ensuremath{<0.01}}}
\expandafter\def\csname GW231025_142306_GSTLALPBNS\endcsname{\reviewed{\ensuremath{<0.01}}}
\expandafter\def\csname GW231026_130704_GSTLALPBNS\endcsname{\reviewed{\ensuremath{<0.01}}}
\expandafter\def\csname GW231028_153006_GSTLALPBNS\endcsname{\reviewed{\ensuremath{<0.01}}}
\expandafter\def\csname GW231029_111508_GSTLALPBNS\endcsname{\reviewed{\ensuremath{<0.01}}}
\expandafter\def\csname GW231102_052214_GSTLALPBNS\endcsname{\reviewed{\text{--}}}
\expandafter\def\csname GW231102_071736_GSTLALPBNS\endcsname{\reviewed{\ensuremath{<0.01}}}
\expandafter\def\csname GW231102_232433_GSTLALPBNS\endcsname{\reviewed{\text{--}}}
\expandafter\def\csname GW231104_133418_GSTLALPBNS\endcsname{\reviewed{\ensuremath{<0.01}}}
\expandafter\def\csname GW231108_125142_GSTLALPBNS\endcsname{\reviewed{\ensuremath{<0.01}}}
\expandafter\def\csname GW231110_040320_GSTLALPBNS\endcsname{\reviewed{\ensuremath{<0.01}}}
\expandafter\def\csname GW231113_062050_GSTLALPBNS\endcsname{\reviewed{\ensuremath{<0.01}}}
\expandafter\def\csname GW231113_112825_GSTLALPBNS\endcsname{\reviewed{\ensuremath{<0.01}}}
\expandafter\def\csname GW231113_122623_GSTLALPBNS\endcsname{\reviewed{\ensuremath{<0.01}}}
\expandafter\def\csname GW231113_150041_GSTLALPBNS\endcsname{\reviewed{\ensuremath{<0.01}}}
\expandafter\def\csname GW231113_200417_GSTLALPBNS\endcsname{\reviewed{\ensuremath{<0.01}}}
\expandafter\def\csname GW231114_043211_GSTLALPBNS\endcsname{\reviewed{\ensuremath{<0.01}}}
\expandafter\def\csname GW231118_005626_GSTLALPBNS\endcsname{\reviewed{\ensuremath{<0.01}}}
\expandafter\def\csname GW231118_071402_GSTLALPBNS\endcsname{\reviewed{\ensuremath{<0.01}}}
\expandafter\def\csname GW231118_090602_GSTLALPBNS\endcsname{\reviewed{\ensuremath{<0.01}}}
\expandafter\def\csname GW231119_075248_GSTLALPBNS\endcsname{\reviewed{\ensuremath{<0.01}}}
\expandafter\def\csname GW231120_022103_GSTLALPBNS\endcsname{\reviewed{\ensuremath{<0.01}}}
\expandafter\def\csname GW231123_135430_GSTLALPBNS\endcsname{\reviewed{\ensuremath{<0.01}}}
\expandafter\def\csname GW231126_010928_GSTLALPBNS\endcsname{\reviewed{\ensuremath{<0.01}}}
\expandafter\def\csname GW231127_061546_GSTLALPBNS\endcsname{\reviewed{\ensuremath{<0.01}}}
\expandafter\def\csname GW231127_165300_GSTLALPBNS\endcsname{\reviewed{\ensuremath{<0.01}}}
\expandafter\def\csname GW231129_081745_GSTLALPBNS\endcsname{\reviewed{\ensuremath{<0.01}}}
\expandafter\def\csname GW231204_090648_GSTLALPBNS\endcsname{\reviewed{\ensuremath{<0.01}}}
\expandafter\def\csname GW231206_010629_GSTLALPBNS\endcsname{\reviewed{\ensuremath{<0.01}}}
\expandafter\def\csname GW231206_233134_GSTLALPBNS\endcsname{\reviewed{\ensuremath{<0.01}}}
\expandafter\def\csname GW231206_233901_GSTLALPBNS\endcsname{\reviewed{\ensuremath{<0.01}}}
\expandafter\def\csname GW231213_111417_GSTLALPBNS\endcsname{\reviewed{\ensuremath{<0.01}}}
\expandafter\def\csname GW231220_173406_GSTLALPBNS\endcsname{\reviewed{\ensuremath{<0.01}}}
\expandafter\def\csname GW231221_135041_GSTLALPBNS\endcsname{\reviewed{\ensuremath{<0.01}}}
\expandafter\def\csname GW231223_032836_GSTLALPBNS\endcsname{\reviewed{\ensuremath{<0.01}}}
\expandafter\def\csname GW231223_075055_GSTLALPBNS\endcsname{\reviewed{\ensuremath{<0.01}}}
\expandafter\def\csname GW231223_202619_GSTLALPBNS\endcsname{\reviewed{\ensuremath{<0.01}}}
\expandafter\def\csname GW231224_024321_GSTLALPBNS\endcsname{\reviewed{\ensuremath{<0.01}}}
\expandafter\def\csname GW231226_101520_GSTLALPBNS\endcsname{\reviewed{\ensuremath{<0.01}}}
\expandafter\def\csname GW231230_170116_GSTLALPBNS\endcsname{\reviewed{\ensuremath{<0.01}}}
\expandafter\def\csname GW231231_120147_GSTLALPBNS\endcsname{\reviewed{\ensuremath{<0.01}}}
\expandafter\def\csname GW231231_154016_GSTLALPBNS\endcsname{\reviewed{\ensuremath{<0.01}}}
\expandafter\def\csname GW240104_164932_GSTLALPBNS\endcsname{\reviewed{\ensuremath{<0.01}}}
\expandafter\def\csname GW240105_151143_GSTLALPBNS\endcsname{\reviewed{\text{--}}}
\expandafter\def\csname GW240107_013215_GSTLALPBNS\endcsname{\reviewed{\ensuremath{<0.01}}}
\expandafter\def\csname GW240109_050431_GSTLALPBNS\endcsname{\reviewed{\ensuremath{<0.01}}}

\expandafter\def\csname GW230517_044807_GSTLALPNSBH\endcsname{\reviewed{\ensuremath{<0.01}}}
\expandafter\def\csname GW230518_125908_GSTLALPNSBH\endcsname{\reviewed{0.31}}
\expandafter\def\csname GW230528_145129_GSTLALPNSBH\endcsname{\reviewed{\ensuremath{<0.01}}}
\expandafter\def\csname GW230529_181500_GSTLALPNSBH\endcsname{\reviewed{0.93}}
\expandafter\def\csname GW230531_141100_GSTLALPNSBH\endcsname{\reviewed{\text{--}}}
\expandafter\def\csname GW230601_224134_GSTLALPNSBH\endcsname{\reviewed{\ensuremath{<0.01}}}
\expandafter\def\csname GW230603_174756_GSTLALPNSBH\endcsname{\reviewed{\text{--}}}
\expandafter\def\csname GW230605_065343_GSTLALPNSBH\endcsname{\reviewed{\ensuremath{<0.01}}}
\expandafter\def\csname GW230606_004305_GSTLALPNSBH\endcsname{\reviewed{\ensuremath{<0.01}}}
\expandafter\def\csname GW230606_024545_GSTLALPNSBH\endcsname{\reviewed{\ensuremath{<0.01}}}
\expandafter\def\csname GW230606_065320_GSTLALPNSBH\endcsname{\reviewed{\ensuremath{<0.01}}}
\expandafter\def\csname GW230608_205047_GSTLALPNSBH\endcsname{\reviewed{\ensuremath{<0.01}}}
\expandafter\def\csname GW230609_010824_GSTLALPNSBH\endcsname{\reviewed{\ensuremath{<0.01}}}
\expandafter\def\csname GW230609_064958_GSTLALPNSBH\endcsname{\reviewed{\ensuremath{<0.01}}}
\expandafter\def\csname GW230610_061439_GSTLALPNSBH\endcsname{\reviewed{\ensuremath{<0.01}}}
\expandafter\def\csname GW230615_160825_GSTLALPNSBH\endcsname{\reviewed{\ensuremath{<0.01}}}
\expandafter\def\csname GW230618_102550_GSTLALPNSBH\endcsname{\reviewed{\ensuremath{<0.01}}}
\expandafter\def\csname GW230624_113103_GSTLALPNSBH\endcsname{\reviewed{\ensuremath{<0.01}}}
\expandafter\def\csname GW230624_214944_GSTLALPNSBH\endcsname{\reviewed{\ensuremath{<0.01}}}
\expandafter\def\csname GW230625_211655_GSTLALPNSBH\endcsname{\reviewed{\ensuremath{<0.01}}}
\expandafter\def\csname GW230627_015337_GSTLALPNSBH\endcsname{\reviewed{\ensuremath{<0.01}}}
\expandafter\def\csname GW230628_231200_GSTLALPNSBH\endcsname{\reviewed{\ensuremath{<0.01}}}
\expandafter\def\csname GW230630_070659_GSTLALPNSBH\endcsname{\reviewed{\ensuremath{<0.01}}}
\expandafter\def\csname GW230630_125806_GSTLALPNSBH\endcsname{\reviewed{\ensuremath{<0.01}}}
\expandafter\def\csname GW230630_234532_GSTLALPNSBH\endcsname{\reviewed{\ensuremath{<0.01}}}
\expandafter\def\csname GW230702_162025_GSTLALPNSBH\endcsname{\reviewed{\ensuremath{<0.01}}}
\expandafter\def\csname GW230702_185453_GSTLALPNSBH\endcsname{\reviewed{\ensuremath{<0.01}}}
\expandafter\def\csname GW230704_021211_GSTLALPNSBH\endcsname{\reviewed{\ensuremath{<0.01}}}
\expandafter\def\csname GW230704_212616_GSTLALPNSBH\endcsname{\reviewed{\ensuremath{<0.01}}}
\expandafter\def\csname GW230706_104333_GSTLALPNSBH\endcsname{\reviewed{\ensuremath{<0.01}}}
\expandafter\def\csname GW230707_124047_GSTLALPNSBH\endcsname{\reviewed{\ensuremath{<0.01}}}
\expandafter\def\csname GW230708_053705_GSTLALPNSBH\endcsname{\reviewed{\ensuremath{<0.01}}}
\expandafter\def\csname GW230708_071859_GSTLALPNSBH\endcsname{\reviewed{\ensuremath{<0.01}}}
\expandafter\def\csname GW230708_230935_GSTLALPNSBH\endcsname{\reviewed{\ensuremath{<0.01}}}
\expandafter\def\csname GW230709_063445_GSTLALPNSBH\endcsname{\reviewed{\ensuremath{<0.01}}}
\expandafter\def\csname GW230709_122727_GSTLALPNSBH\endcsname{\reviewed{\ensuremath{<0.01}}}
\expandafter\def\csname GW230712_090405_GSTLALPNSBH\endcsname{\reviewed{\ensuremath{<0.01}}}
\expandafter\def\csname GW230717_102139_GSTLALPNSBH\endcsname{\reviewed{\ensuremath{<0.01}}}
\expandafter\def\csname GW230721_222634_GSTLALPNSBH\endcsname{\reviewed{\text{--}}}
\expandafter\def\csname GW230723_084820_GSTLALPNSBH\endcsname{\reviewed{\text{--}}}
\expandafter\def\csname GW230723_101834_GSTLALPNSBH\endcsname{\reviewed{\ensuremath{<0.01}}}
\expandafter\def\csname GW230726_002940_GSTLALPNSBH\endcsname{\reviewed{\ensuremath{<0.01}}}
\expandafter\def\csname GW230728_083628_GSTLALPNSBH\endcsname{\reviewed{\ensuremath{<0.01}}}
\expandafter\def\csname GW230729_082317_GSTLALPNSBH\endcsname{\reviewed{\ensuremath{<0.01}}}
\expandafter\def\csname GW230731_215307_GSTLALPNSBH\endcsname{\reviewed{\ensuremath{<0.01}}}
\expandafter\def\csname GW230803_033412_GSTLALPNSBH\endcsname{\reviewed{\ensuremath{<0.01}}}
\expandafter\def\csname GW230805_034249_GSTLALPNSBH\endcsname{\reviewed{\ensuremath{<0.01}}}
\expandafter\def\csname GW230806_204041_GSTLALPNSBH\endcsname{\reviewed{\ensuremath{<0.01}}}
\expandafter\def\csname GW230807_205045_GSTLALPNSBH\endcsname{\reviewed{\ensuremath{<0.01}}}
\expandafter\def\csname GW230811_032116_GSTLALPNSBH\endcsname{\reviewed{\ensuremath{<0.01}}}
\expandafter\def\csname GW230814_061920_GSTLALPNSBH\endcsname{\reviewed{\ensuremath{<0.01}}}
\expandafter\def\csname GW230814_230901_GSTLALPNSBH\endcsname{\reviewed{\ensuremath{<0.01}}}
\expandafter\def\csname GW230817_212349_GSTLALPNSBH\endcsname{\reviewed{\ensuremath{<0.01}}}
\expandafter\def\csname GW230819_171910_GSTLALPNSBH\endcsname{\reviewed{\ensuremath{<0.01}}}
\expandafter\def\csname GW230820_212515_GSTLALPNSBH\endcsname{\reviewed{\ensuremath{<0.01}}}
\expandafter\def\csname GW230822_230337_GSTLALPNSBH\endcsname{\reviewed{\ensuremath{<0.01}}}
\expandafter\def\csname GW230823_142524_GSTLALPNSBH\endcsname{\reviewed{\text{--}}}
\expandafter\def\csname GW230824_033047_GSTLALPNSBH\endcsname{\reviewed{\ensuremath{<0.01}}}
\expandafter\def\csname GW230824_135331_GSTLALPNSBH\endcsname{\reviewed{\text{--}}}
\expandafter\def\csname GW230825_041334_GSTLALPNSBH\endcsname{\reviewed{\ensuremath{<0.01}}}
\expandafter\def\csname GW230830_064744_GSTLALPNSBH\endcsname{\reviewed{\ensuremath{<0.01}}}
\expandafter\def\csname GW230831_015414_GSTLALPNSBH\endcsname{\reviewed{\ensuremath{<0.01}}}
\expandafter\def\csname GW230831_134621_GSTLALPNSBH\endcsname{\reviewed{\ensuremath{<0.01}}}
\expandafter\def\csname GW230902_122814_GSTLALPNSBH\endcsname{\reviewed{\text{--}}}
\expandafter\def\csname GW230902_150325_GSTLALPNSBH\endcsname{\reviewed{\ensuremath{<0.01}}}
\expandafter\def\csname GW230902_172430_GSTLALPNSBH\endcsname{\reviewed{\ensuremath{<0.01}}}
\expandafter\def\csname GW230902_224555_GSTLALPNSBH\endcsname{\reviewed{\ensuremath{<0.01}}}
\expandafter\def\csname GW230904_051013_GSTLALPNSBH\endcsname{\reviewed{\ensuremath{<0.01}}}
\expandafter\def\csname GW230904_152545_GSTLALPNSBH\endcsname{\reviewed{\text{--}}}
\expandafter\def\csname GW230911_195324_GSTLALPNSBH\endcsname{\reviewed{\ensuremath{<0.01}}}
\expandafter\def\csname GW230914_111401_GSTLALPNSBH\endcsname{\reviewed{\ensuremath{<0.01}}}
\expandafter\def\csname GW230919_215712_GSTLALPNSBH\endcsname{\reviewed{\ensuremath{<0.01}}}
\expandafter\def\csname GW230920_064709_GSTLALPNSBH\endcsname{\reviewed{\ensuremath{<0.01}}}
\expandafter\def\csname GW230920_071124_GSTLALPNSBH\endcsname{\reviewed{\ensuremath{<0.01}}}
\expandafter\def\csname GW230922_020344_GSTLALPNSBH\endcsname{\reviewed{\ensuremath{<0.01}}}
\expandafter\def\csname GW230922_040658_GSTLALPNSBH\endcsname{\reviewed{\ensuremath{<0.01}}}
\expandafter\def\csname GW230924_124453_GSTLALPNSBH\endcsname{\reviewed{\ensuremath{<0.01}}}
\expandafter\def\csname GW230925_143957_GSTLALPNSBH\endcsname{\reviewed{\text{--}}}
\expandafter\def\csname GW230927_043729_GSTLALPNSBH\endcsname{\reviewed{\ensuremath{<0.01}}}
\expandafter\def\csname GW230927_153832_GSTLALPNSBH\endcsname{\reviewed{\ensuremath{<0.01}}}
\expandafter\def\csname GW230928_215827_GSTLALPNSBH\endcsname{\reviewed{\ensuremath{<0.01}}}
\expandafter\def\csname GW230930_110730_GSTLALPNSBH\endcsname{\reviewed{\ensuremath{<0.01}}}
\expandafter\def\csname GW231001_140220_GSTLALPNSBH\endcsname{\reviewed{\ensuremath{<0.01}}}
\expandafter\def\csname GW231002_143916_GSTLALPNSBH\endcsname{\reviewed{\ensuremath{<0.01}}}
\expandafter\def\csname GW231004_232346_GSTLALPNSBH\endcsname{\reviewed{\ensuremath{<0.01}}}
\expandafter\def\csname GW231005_021030_GSTLALPNSBH\endcsname{\reviewed{\ensuremath{<0.01}}}
\expandafter\def\csname GW231005_091549_GSTLALPNSBH\endcsname{\reviewed{\ensuremath{<0.01}}}
\expandafter\def\csname GW231005_144455_GSTLALPNSBH\endcsname{\reviewed{\text{--}}}
\expandafter\def\csname GW231007_134720_GSTLALPNSBH\endcsname{\reviewed{\ensuremath{<0.01}}}
\expandafter\def\csname GW231008_142521_GSTLALPNSBH\endcsname{\reviewed{\ensuremath{<0.01}}}
\expandafter\def\csname GW231013_135504_GSTLALPNSBH\endcsname{\reviewed{\text{--}}}
\expandafter\def\csname GW231014_040532_GSTLALPNSBH\endcsname{\reviewed{\ensuremath{<0.01}}}
\expandafter\def\csname GW231018_233037_GSTLALPNSBH\endcsname{\reviewed{\ensuremath{<0.01}}}
\expandafter\def\csname GW231020_142947_GSTLALPNSBH\endcsname{\reviewed{\ensuremath{<0.01}}}
\expandafter\def\csname GW231024_023603_GSTLALPNSBH\endcsname{\reviewed{\ensuremath{<0.01}}}
\expandafter\def\csname GW231025_142306_GSTLALPNSBH\endcsname{\reviewed{\ensuremath{<0.01}}}
\expandafter\def\csname GW231026_130704_GSTLALPNSBH\endcsname{\reviewed{\ensuremath{<0.01}}}
\expandafter\def\csname GW231028_153006_GSTLALPNSBH\endcsname{\reviewed{\ensuremath{<0.01}}}
\expandafter\def\csname GW231029_111508_GSTLALPNSBH\endcsname{\reviewed{\ensuremath{<0.01}}}
\expandafter\def\csname GW231102_052214_GSTLALPNSBH\endcsname{\reviewed{\text{--}}}
\expandafter\def\csname GW231102_071736_GSTLALPNSBH\endcsname{\reviewed{\ensuremath{<0.01}}}
\expandafter\def\csname GW231102_232433_GSTLALPNSBH\endcsname{\reviewed{\text{--}}}
\expandafter\def\csname GW231104_133418_GSTLALPNSBH\endcsname{\reviewed{\ensuremath{<0.01}}}
\expandafter\def\csname GW231108_125142_GSTLALPNSBH\endcsname{\reviewed{\ensuremath{<0.01}}}
\expandafter\def\csname GW231110_040320_GSTLALPNSBH\endcsname{\reviewed{\ensuremath{<0.01}}}
\expandafter\def\csname GW231113_062050_GSTLALPNSBH\endcsname{\reviewed{\ensuremath{<0.01}}}
\expandafter\def\csname GW231113_112825_GSTLALPNSBH\endcsname{\reviewed{\ensuremath{<0.01}}}
\expandafter\def\csname GW231113_122623_GSTLALPNSBH\endcsname{\reviewed{\ensuremath{<0.01}}}
\expandafter\def\csname GW231113_150041_GSTLALPNSBH\endcsname{\reviewed{\ensuremath{<0.01}}}
\expandafter\def\csname GW231113_200417_GSTLALPNSBH\endcsname{\reviewed{\ensuremath{<0.01}}}
\expandafter\def\csname GW231114_043211_GSTLALPNSBH\endcsname{\reviewed{\ensuremath{<0.01}}}
\expandafter\def\csname GW231118_005626_GSTLALPNSBH\endcsname{\reviewed{\ensuremath{<0.01}}}
\expandafter\def\csname GW231118_071402_GSTLALPNSBH\endcsname{\reviewed{\ensuremath{<0.01}}}
\expandafter\def\csname GW231118_090602_GSTLALPNSBH\endcsname{\reviewed{\ensuremath{<0.01}}}
\expandafter\def\csname GW231119_075248_GSTLALPNSBH\endcsname{\reviewed{\ensuremath{<0.01}}}
\expandafter\def\csname GW231120_022103_GSTLALPNSBH\endcsname{\reviewed{\ensuremath{<0.01}}}
\expandafter\def\csname GW231123_135430_GSTLALPNSBH\endcsname{\reviewed{\ensuremath{<0.01}}}
\expandafter\def\csname GW231126_010928_GSTLALPNSBH\endcsname{\reviewed{\ensuremath{<0.01}}}
\expandafter\def\csname GW231127_061546_GSTLALPNSBH\endcsname{\reviewed{\ensuremath{<0.01}}}
\expandafter\def\csname GW231127_165300_GSTLALPNSBH\endcsname{\reviewed{\ensuremath{<0.01}}}
\expandafter\def\csname GW231129_081745_GSTLALPNSBH\endcsname{\reviewed{\ensuremath{<0.01}}}
\expandafter\def\csname GW231204_090648_GSTLALPNSBH\endcsname{\reviewed{\ensuremath{<0.01}}}
\expandafter\def\csname GW231206_010629_GSTLALPNSBH\endcsname{\reviewed{\ensuremath{<0.01}}}
\expandafter\def\csname GW231206_233134_GSTLALPNSBH\endcsname{\reviewed{\ensuremath{<0.01}}}
\expandafter\def\csname GW231206_233901_GSTLALPNSBH\endcsname{\reviewed{\ensuremath{<0.01}}}
\expandafter\def\csname GW231213_111417_GSTLALPNSBH\endcsname{\reviewed{\ensuremath{<0.01}}}
\expandafter\def\csname GW231220_173406_GSTLALPNSBH\endcsname{\reviewed{\ensuremath{<0.01}}}
\expandafter\def\csname GW231221_135041_GSTLALPNSBH\endcsname{\reviewed{\ensuremath{<0.01}}}
\expandafter\def\csname GW231223_032836_GSTLALPNSBH\endcsname{\reviewed{\ensuremath{<0.01}}}
\expandafter\def\csname GW231223_075055_GSTLALPNSBH\endcsname{\reviewed{\ensuremath{<0.01}}}
\expandafter\def\csname GW231223_202619_GSTLALPNSBH\endcsname{\reviewed{\ensuremath{<0.01}}}
\expandafter\def\csname GW231224_024321_GSTLALPNSBH\endcsname{\reviewed{\ensuremath{<0.01}}}
\expandafter\def\csname GW231226_101520_GSTLALPNSBH\endcsname{\reviewed{\ensuremath{<0.01}}}
\expandafter\def\csname GW231230_170116_GSTLALPNSBH\endcsname{\reviewed{\ensuremath{<0.01}}}
\expandafter\def\csname GW231231_120147_GSTLALPNSBH\endcsname{\reviewed{\ensuremath{<0.01}}}
\expandafter\def\csname GW231231_154016_GSTLALPNSBH\endcsname{\reviewed{\ensuremath{<0.01}}}
\expandafter\def\csname GW240104_164932_GSTLALPNSBH\endcsname{\reviewed{\ensuremath{<0.01}}}
\expandafter\def\csname GW240105_151143_GSTLALPNSBH\endcsname{\reviewed{\text{--}}}
\expandafter\def\csname GW240107_013215_GSTLALPNSBH\endcsname{\reviewed{\ensuremath{<0.01}}}
\expandafter\def\csname GW240109_050431_GSTLALPNSBH\endcsname{\reviewed{\ensuremath{<0.01}}}

\expandafter\def\csname GW230517_044807_MBTAPTERRES\endcsname{\reviewed{\text{--}}}
\expandafter\def\csname GW230518_125908_MBTAPTERRES\endcsname{\reviewed{0.0}}
\expandafter\def\csname GW230528_145129_MBTAPTERRES\endcsname{\reviewed{\text{--}}}
\expandafter\def\csname GW230529_181500_MBTAPTERRES\endcsname{\reviewed{0.00011697}}
\expandafter\def\csname GW230531_141100_MBTAPTERRES\endcsname{\reviewed{\text{--}}}
\expandafter\def\csname GW230601_224134_MBTAPTERRES\endcsname{\reviewed{0.002527796}}
\expandafter\def\csname GW230603_174756_MBTAPTERRES\endcsname{\reviewed{0.965194607}}
\expandafter\def\csname GW230605_065343_MBTAPTERRES\endcsname{\reviewed{2.24e-07}}
\expandafter\def\csname GW230606_004305_MBTAPTERRES\endcsname{\reviewed{0.168039094}}
\expandafter\def\csname GW230606_024545_MBTAPTERRES\endcsname{\reviewed{\text{--}}}
\expandafter\def\csname GW230606_065320_MBTAPTERRES\endcsname{\reviewed{\text{--}}}
\expandafter\def\csname GW230608_205047_MBTAPTERRES\endcsname{\reviewed{0.04127383}}
\expandafter\def\csname GW230609_010824_MBTAPTERRES\endcsname{\reviewed{0.603824292}}
\expandafter\def\csname GW230609_064958_MBTAPTERRES\endcsname{\reviewed{0.266228683}}
\expandafter\def\csname GW230610_061439_MBTAPTERRES\endcsname{\reviewed{\text{--}}}
\expandafter\def\csname GW230615_160825_MBTAPTERRES\endcsname{\reviewed{\text{--}}}
\expandafter\def\csname GW230618_102550_MBTAPTERRES\endcsname{\reviewed{\text{--}}}
\expandafter\def\csname GW230624_113103_MBTAPTERRES\endcsname{\reviewed{0.004819965}}
\expandafter\def\csname GW230624_214944_MBTAPTERRES\endcsname{\reviewed{\text{--}}}
\expandafter\def\csname GW230625_211655_MBTAPTERRES\endcsname{\reviewed{0.975712307}}
\expandafter\def\csname GW230627_015337_MBTAPTERRES\endcsname{\reviewed{0.0}}
\expandafter\def\csname GW230628_231200_MBTAPTERRES\endcsname{\reviewed{1.7e-08}}
\expandafter\def\csname GW230630_070659_MBTAPTERRES\endcsname{\reviewed{\text{--}}}
\expandafter\def\csname GW230630_125806_MBTAPTERRES\endcsname{\reviewed{0.128254473}}
\expandafter\def\csname GW230630_234532_MBTAPTERRES\endcsname{\reviewed{0.000207575}}
\expandafter\def\csname GW230702_162025_MBTAPTERRES\endcsname{\reviewed{0.397200043}}
\expandafter\def\csname GW230702_185453_MBTAPTERRES\endcsname{\reviewed{0.033363864}}
\expandafter\def\csname GW230704_021211_MBTAPTERRES\endcsname{\reviewed{0.219267688}}
\expandafter\def\csname GW230704_212616_MBTAPTERRES\endcsname{\reviewed{0.065014569}}
\expandafter\def\csname GW230706_104333_MBTAPTERRES\endcsname{\reviewed{\text{--}}}
\expandafter\def\csname GW230707_124047_MBTAPTERRES\endcsname{\reviewed{0.014889537}}
\expandafter\def\csname GW230708_053705_MBTAPTERRES\endcsname{\reviewed{0.851640484}}
\expandafter\def\csname GW230708_071859_MBTAPTERRES\endcsname{\reviewed{0.89585993}}
\expandafter\def\csname GW230708_230935_MBTAPTERRES\endcsname{\reviewed{0.039555617}}
\expandafter\def\csname GW230709_063445_MBTAPTERRES\endcsname{\reviewed{0.916811029}}
\expandafter\def\csname GW230709_122727_MBTAPTERRES\endcsname{\reviewed{0.522906005}}
\expandafter\def\csname GW230712_090405_MBTAPTERRES\endcsname{\reviewed{\text{--}}}
\expandafter\def\csname GW230717_102139_MBTAPTERRES\endcsname{\reviewed{0.884209875}}
\expandafter\def\csname GW230721_222634_MBTAPTERRES\endcsname{\reviewed{0.273570149}}
\expandafter\def\csname GW230723_084820_MBTAPTERRES\endcsname{\reviewed{\text{--}}}
\expandafter\def\csname GW230723_101834_MBTAPTERRES\endcsname{\reviewed{0.000990643}}
\expandafter\def\csname GW230726_002940_MBTAPTERRES\endcsname{\reviewed{\text{--}}}
\expandafter\def\csname GW230728_083628_MBTAPTERRES\endcsname{\reviewed{\text{--}}}
\expandafter\def\csname GW230729_082317_MBTAPTERRES\endcsname{\reviewed{\text{--}}}
\expandafter\def\csname GW230731_215307_MBTAPTERRES\endcsname{\reviewed{0.0}}
\expandafter\def\csname GW230803_033412_MBTAPTERRES\endcsname{\reviewed{0.651963475}}
\expandafter\def\csname GW230805_034249_MBTAPTERRES\endcsname{\reviewed{0.380333184}}
\expandafter\def\csname GW230806_204041_MBTAPTERRES\endcsname{\reviewed{0.028816606}}
\expandafter\def\csname GW230807_205045_MBTAPTERRES\endcsname{\reviewed{\text{--}}}
\expandafter\def\csname GW230811_032116_MBTAPTERRES\endcsname{\reviewed{4.062e-05}}
\expandafter\def\csname GW230814_061920_MBTAPTERRES\endcsname{\reviewed{0.007888449}}
\expandafter\def\csname GW230814_230901_MBTAPTERRES\endcsname{\reviewed{\text{--}}}
\expandafter\def\csname GW230817_212349_MBTAPTERRES\endcsname{\reviewed{0.990407937}}
\expandafter\def\csname GW230819_171910_MBTAPTERRES\endcsname{\reviewed{\text{--}}}
\expandafter\def\csname GW230820_212515_MBTAPTERRES\endcsname{\reviewed{0.038176461}}
\expandafter\def\csname GW230822_230337_MBTAPTERRES\endcsname{\reviewed{0.920048449}}
\expandafter\def\csname GW230823_142524_MBTAPTERRES\endcsname{\reviewed{0.140777606}}
\expandafter\def\csname GW230824_033047_MBTAPTERRES\endcsname{\reviewed{0.00379163}}
\expandafter\def\csname GW230824_135331_MBTAPTERRES\endcsname{\reviewed{\text{--}}}
\expandafter\def\csname GW230825_041334_MBTAPTERRES\endcsname{\reviewed{0.155538024}}
\expandafter\def\csname GW230830_064744_MBTAPTERRES\endcsname{\reviewed{\text{--}}}
\expandafter\def\csname GW230831_015414_MBTAPTERRES\endcsname{\reviewed{0.127928452}}
\expandafter\def\csname GW230831_134621_MBTAPTERRES\endcsname{\reviewed{0.661181239}}
\expandafter\def\csname GW230902_122814_MBTAPTERRES\endcsname{\reviewed{0.161660054}}
\expandafter\def\csname GW230902_150325_MBTAPTERRES\endcsname{\reviewed{\text{--}}}
\expandafter\def\csname GW230902_172430_MBTAPTERRES\endcsname{\reviewed{0.930303021}}
\expandafter\def\csname GW230902_224555_MBTAPTERRES\endcsname{\reviewed{\text{--}}}
\expandafter\def\csname GW230904_051013_MBTAPTERRES\endcsname{\reviewed{2.1939e-05}}
\expandafter\def\csname GW230904_152545_MBTAPTERRES\endcsname{\reviewed{0.807442998}}
\expandafter\def\csname GW230911_195324_MBTAPTERRES\endcsname{\reviewed{\text{--}}}
\expandafter\def\csname GW230914_111401_MBTAPTERRES\endcsname{\reviewed{2.1e-08}}
\expandafter\def\csname GW230919_215712_MBTAPTERRES\endcsname{\reviewed{0.0}}
\expandafter\def\csname GW230920_064709_MBTAPTERRES\endcsname{\reviewed{0.969939004}}
\expandafter\def\csname GW230920_071124_MBTAPTERRES\endcsname{\reviewed{0.016574767}}
\expandafter\def\csname GW230922_020344_MBTAPTERRES\endcsname{\reviewed{1.7828e-05}}
\expandafter\def\csname GW230922_040658_MBTAPTERRES\endcsname{\reviewed{0.000104966}}
\expandafter\def\csname GW230924_124453_MBTAPTERRES\endcsname{\reviewed{3.957e-06}}
\expandafter\def\csname GW230925_143957_MBTAPTERRES\endcsname{\reviewed{0.449788181}}
\expandafter\def\csname GW230927_043729_MBTAPTERRES\endcsname{\reviewed{0.000261239}}
\expandafter\def\csname GW230927_153832_MBTAPTERRES\endcsname{\reviewed{0.0}}
\expandafter\def\csname GW230928_215827_MBTAPTERRES\endcsname{\reviewed{0.120058964}}
\expandafter\def\csname GW230930_110730_MBTAPTERRES\endcsname{\reviewed{0.108003536}}
\expandafter\def\csname GW231001_140220_MBTAPTERRES\endcsname{\reviewed{6.6569e-05}}
\expandafter\def\csname GW231002_143916_MBTAPTERRES\endcsname{\reviewed{0.09844002}}
\expandafter\def\csname GW231004_232346_MBTAPTERRES\endcsname{\reviewed{\text{--}}}
\expandafter\def\csname GW231005_021030_MBTAPTERRES\endcsname{\reviewed{0.003724153}}
\expandafter\def\csname GW231005_091549_MBTAPTERRES\endcsname{\reviewed{0.208271504}}
\expandafter\def\csname GW231005_144455_MBTAPTERRES\endcsname{\reviewed{\text{--}}}
\expandafter\def\csname GW231007_134720_MBTAPTERRES\endcsname{\reviewed{\text{--}}}
\expandafter\def\csname GW231008_142521_MBTAPTERRES\endcsname{\reviewed{0.141207036}}
\expandafter\def\csname GW231013_135504_MBTAPTERRES\endcsname{\reviewed{\text{--}}}
\expandafter\def\csname GW231014_040532_MBTAPTERRES\endcsname{\reviewed{0.11526486}}
\expandafter\def\csname GW231018_233037_MBTAPTERRES\endcsname{\reviewed{0.072886549}}
\expandafter\def\csname GW231020_142947_MBTAPTERRES\endcsname{\reviewed{1e-09}}
\expandafter\def\csname GW231024_023603_MBTAPTERRES\endcsname{\reviewed{\text{--}}}
\expandafter\def\csname GW231025_142306_MBTAPTERRES\endcsname{\reviewed{\text{--}}}
\expandafter\def\csname GW231026_130704_MBTAPTERRES\endcsname{\reviewed{0.983239141}}
\expandafter\def\csname GW231028_153006_MBTAPTERRES\endcsname{\reviewed{1.436e-06}}
\expandafter\def\csname GW231029_111508_MBTAPTERRES\endcsname{\reviewed{\text{--}}}
\expandafter\def\csname GW231102_052214_MBTAPTERRES\endcsname{\reviewed{0.281071039}}
\expandafter\def\csname GW231102_071736_MBTAPTERRES\endcsname{\reviewed{2e-09}}
\expandafter\def\csname GW231102_232433_MBTAPTERRES\endcsname{\reviewed{0.199564468}}
\expandafter\def\csname GW231104_133418_MBTAPTERRES\endcsname{\reviewed{3.5e-08}}
\expandafter\def\csname GW231108_125142_MBTAPTERRES\endcsname{\reviewed{4.9239e-05}}
\expandafter\def\csname GW231110_040320_MBTAPTERRES\endcsname{\reviewed{0.000403505}}
\expandafter\def\csname GW231113_062050_MBTAPTERRES\endcsname{\reviewed{0.945737128}}
\expandafter\def\csname GW231113_112825_MBTAPTERRES\endcsname{\reviewed{\text{--}}}
\expandafter\def\csname GW231113_122623_MBTAPTERRES\endcsname{\reviewed{0.835927696}}
\expandafter\def\csname GW231113_150041_MBTAPTERRES\endcsname{\reviewed{0.958891313}}
\expandafter\def\csname GW231113_200417_MBTAPTERRES\endcsname{\reviewed{2.7539e-05}}
\expandafter\def\csname GW231114_043211_MBTAPTERRES\endcsname{\reviewed{0.000114097}}
\expandafter\def\csname GW231118_005626_MBTAPTERRES\endcsname{\reviewed{1.275e-06}}
\expandafter\def\csname GW231118_071402_MBTAPTERRES\endcsname{\reviewed{0.06505265}}
\expandafter\def\csname GW231118_090602_MBTAPTERRES\endcsname{\reviewed{1.9e-08}}
\expandafter\def\csname GW231119_075248_MBTAPTERRES\endcsname{\reviewed{0.165683394}}
\expandafter\def\csname GW231120_022103_MBTAPTERRES\endcsname{\reviewed{0.549382735}}
\expandafter\def\csname GW231123_135430_MBTAPTERRES\endcsname{\reviewed{0.004471695}}
\expandafter\def\csname GW231126_010928_MBTAPTERRES\endcsname{\reviewed{0.286200549}}
\expandafter\def\csname GW231127_061546_MBTAPTERRES\endcsname{\reviewed{0.836470622}}
\expandafter\def\csname GW231127_165300_MBTAPTERRES\endcsname{\reviewed{0.037460276}}
\expandafter\def\csname GW231129_081745_MBTAPTERRES\endcsname{\reviewed{0.197990726}}
\expandafter\def\csname GW231204_090648_MBTAPTERRES\endcsname{\reviewed{\text{--}}}
\expandafter\def\csname GW231206_010629_MBTAPTERRES\endcsname{\reviewed{0.416295769}}
\expandafter\def\csname GW231206_233134_MBTAPTERRES\endcsname{\reviewed{0.015614302}}
\expandafter\def\csname GW231206_233901_MBTAPTERRES\endcsname{\reviewed{2.488e-06}}
\expandafter\def\csname GW231213_111417_MBTAPTERRES\endcsname{\reviewed{0.007362951}}
\expandafter\def\csname GW231220_173406_MBTAPTERRES\endcsname{\reviewed{\text{--}}}
\expandafter\def\csname GW231221_135041_MBTAPTERRES\endcsname{\reviewed{0.99135058}}
\expandafter\def\csname GW231223_032836_MBTAPTERRES\endcsname{\reviewed{0.580373487}}
\expandafter\def\csname GW231223_075055_MBTAPTERRES\endcsname{\reviewed{0.149281154}}
\expandafter\def\csname GW231223_202619_MBTAPTERRES\endcsname{\reviewed{\text{--}}}
\expandafter\def\csname GW231224_024321_MBTAPTERRES\endcsname{\reviewed{0.0}}
\expandafter\def\csname GW231226_101520_MBTAPTERRES\endcsname{\reviewed{2.488e-06}}
\expandafter\def\csname GW231230_170116_MBTAPTERRES\endcsname{\reviewed{\text{--}}}
\expandafter\def\csname GW231231_120147_MBTAPTERRES\endcsname{\reviewed{0.965209742}}
\expandafter\def\csname GW231231_154016_MBTAPTERRES\endcsname{\reviewed{\text{--}}}
\expandafter\def\csname GW240104_164932_MBTAPTERRES\endcsname{\reviewed{\text{--}}}
\expandafter\def\csname GW240105_151143_MBTAPTERRES\endcsname{\reviewed{\text{--}}}
\expandafter\def\csname GW240107_013215_MBTAPTERRES\endcsname{\reviewed{0.038039573}}
\expandafter\def\csname GW240109_050431_MBTAPTERRES\endcsname{\reviewed{\text{--}}}

\expandafter\def\csname GW230517_044807_MBTAPASTRO\endcsname{\reviewed{\text{--}}}
\expandafter\def\csname GW230518_125908_MBTAPASTRO\endcsname{\reviewed{\ensuremath{>0.99}}}
\expandafter\def\csname GW230528_145129_MBTAPASTRO\endcsname{\reviewed{\text{--}}}
\expandafter\def\csname GW230529_181500_MBTAPASTRO\endcsname{\reviewed{\ensuremath{>0.99}}}
\expandafter\def\csname GW230531_141100_MBTAPASTRO\endcsname{\reviewed{\text{--}}}
\expandafter\def\csname GW230601_224134_MBTAPASTRO\endcsname{\reviewed{\ensuremath{>0.99}}}
\expandafter\def\csname GW230603_174756_MBTAPASTRO\endcsname{\reviewed{0.03}}
\expandafter\def\csname GW230605_065343_MBTAPASTRO\endcsname{\reviewed{\ensuremath{>0.99}}}
\expandafter\def\csname GW230606_004305_MBTAPASTRO\endcsname{\reviewed{0.83}}
\expandafter\def\csname GW230606_024545_MBTAPASTRO\endcsname{\reviewed{\text{--}}}
\expandafter\def\csname GW230606_065320_MBTAPASTRO\endcsname{\reviewed{\text{--}}}
\expandafter\def\csname GW230608_205047_MBTAPASTRO\endcsname{\reviewed{0.96}}
\expandafter\def\csname GW230609_010824_MBTAPASTRO\endcsname{\reviewed{0.40}}
\expandafter\def\csname GW230609_064958_MBTAPASTRO\endcsname{\reviewed{0.73}}
\expandafter\def\csname GW230610_061439_MBTAPASTRO\endcsname{\reviewed{\text{--}}}
\expandafter\def\csname GW230615_160825_MBTAPASTRO\endcsname{\reviewed{\text{--}}}
\expandafter\def\csname GW230618_102550_MBTAPASTRO\endcsname{\reviewed{\text{--}}}
\expandafter\def\csname GW230624_113103_MBTAPASTRO\endcsname{\reviewed{\ensuremath{>0.99}}}
\expandafter\def\csname GW230624_214944_MBTAPASTRO\endcsname{\reviewed{\text{--}}}
\expandafter\def\csname GW230625_211655_MBTAPASTRO\endcsname{\reviewed{0.02}}
\expandafter\def\csname GW230627_015337_MBTAPASTRO\endcsname{\reviewed{\ensuremath{>0.99}}}
\expandafter\def\csname GW230628_231200_MBTAPASTRO\endcsname{\reviewed{\ensuremath{>0.99}}}
\expandafter\def\csname GW230630_070659_MBTAPASTRO\endcsname{\reviewed{\text{--}}}
\expandafter\def\csname GW230630_125806_MBTAPASTRO\endcsname{\reviewed{0.87}}
\expandafter\def\csname GW230630_234532_MBTAPASTRO\endcsname{\reviewed{\ensuremath{>0.99}}}
\expandafter\def\csname GW230702_162025_MBTAPASTRO\endcsname{\reviewed{0.60}}
\expandafter\def\csname GW230702_185453_MBTAPASTRO\endcsname{\reviewed{0.97}}
\expandafter\def\csname GW230704_021211_MBTAPASTRO\endcsname{\reviewed{0.78}}
\expandafter\def\csname GW230704_212616_MBTAPASTRO\endcsname{\reviewed{0.93}}
\expandafter\def\csname GW230706_104333_MBTAPASTRO\endcsname{\reviewed{\text{--}}}
\expandafter\def\csname GW230707_124047_MBTAPASTRO\endcsname{\reviewed{0.99}}
\expandafter\def\csname GW230708_053705_MBTAPASTRO\endcsname{\reviewed{0.15}}
\expandafter\def\csname GW230708_071859_MBTAPASTRO\endcsname{\reviewed{0.10}}
\expandafter\def\csname GW230708_230935_MBTAPASTRO\endcsname{\reviewed{0.96}}
\expandafter\def\csname GW230709_063445_MBTAPASTRO\endcsname{\reviewed{0.08}}
\expandafter\def\csname GW230709_122727_MBTAPASTRO\endcsname{\reviewed{0.48}}
\expandafter\def\csname GW230712_090405_MBTAPASTRO\endcsname{\reviewed{\text{--}}}
\expandafter\def\csname GW230717_102139_MBTAPASTRO\endcsname{\reviewed{0.12}}
\expandafter\def\csname GW230721_222634_MBTAPASTRO\endcsname{\reviewed{0.73}}
\expandafter\def\csname GW230723_084820_MBTAPASTRO\endcsname{\reviewed{\text{--}}}
\expandafter\def\csname GW230723_101834_MBTAPASTRO\endcsname{\reviewed{\ensuremath{>0.99}}}
\expandafter\def\csname GW230726_002940_MBTAPASTRO\endcsname{\reviewed{\text{--}}}
\expandafter\def\csname GW230728_083628_MBTAPASTRO\endcsname{\reviewed{\text{--}}}
\expandafter\def\csname GW230729_082317_MBTAPASTRO\endcsname{\reviewed{\text{--}}}
\expandafter\def\csname GW230731_215307_MBTAPASTRO\endcsname{\reviewed{\ensuremath{>0.99}}}
\expandafter\def\csname GW230803_033412_MBTAPASTRO\endcsname{\reviewed{0.35}}
\expandafter\def\csname GW230805_034249_MBTAPASTRO\endcsname{\reviewed{0.62}}
\expandafter\def\csname GW230806_204041_MBTAPASTRO\endcsname{\reviewed{0.97}}
\expandafter\def\csname GW230807_205045_MBTAPASTRO\endcsname{\reviewed{\text{--}}}
\expandafter\def\csname GW230811_032116_MBTAPASTRO\endcsname{\reviewed{\ensuremath{>0.99}}}
\expandafter\def\csname GW230814_061920_MBTAPASTRO\endcsname{\reviewed{\ensuremath{>0.99}}}
\expandafter\def\csname GW230814_230901_MBTAPASTRO\endcsname{\reviewed{\text{--}}}
\expandafter\def\csname GW230817_212349_MBTAPASTRO\endcsname{\reviewed{\ensuremath{<0.01}}}
\expandafter\def\csname GW230819_171910_MBTAPASTRO\endcsname{\reviewed{\text{--}}}
\expandafter\def\csname GW230820_212515_MBTAPASTRO\endcsname{\reviewed{0.96}}
\expandafter\def\csname GW230822_230337_MBTAPASTRO\endcsname{\reviewed{0.08}}
\expandafter\def\csname GW230823_142524_MBTAPASTRO\endcsname{\reviewed{0.86}}
\expandafter\def\csname GW230824_033047_MBTAPASTRO\endcsname{\reviewed{\ensuremath{>0.99}}}
\expandafter\def\csname GW230824_135331_MBTAPASTRO\endcsname{\reviewed{\text{--}}}
\expandafter\def\csname GW230825_041334_MBTAPASTRO\endcsname{\reviewed{0.84}}
\expandafter\def\csname GW230830_064744_MBTAPASTRO\endcsname{\reviewed{\text{--}}}
\expandafter\def\csname GW230831_015414_MBTAPASTRO\endcsname{\reviewed{0.87}}
\expandafter\def\csname GW230831_134621_MBTAPASTRO\endcsname{\reviewed{0.34}}
\expandafter\def\csname GW230902_122814_MBTAPASTRO\endcsname{\reviewed{0.84}}
\expandafter\def\csname GW230902_150325_MBTAPASTRO\endcsname{\reviewed{\text{--}}}
\expandafter\def\csname GW230902_172430_MBTAPASTRO\endcsname{\reviewed{0.07}}
\expandafter\def\csname GW230902_224555_MBTAPASTRO\endcsname{\reviewed{\text{--}}}
\expandafter\def\csname GW230904_051013_MBTAPASTRO\endcsname{\reviewed{\ensuremath{>0.99}}}
\expandafter\def\csname GW230904_152545_MBTAPASTRO\endcsname{\reviewed{0.19}}
\expandafter\def\csname GW230911_195324_MBTAPASTRO\endcsname{\reviewed{\text{--}}}
\expandafter\def\csname GW230914_111401_MBTAPASTRO\endcsname{\reviewed{\ensuremath{>0.99}}}
\expandafter\def\csname GW230919_215712_MBTAPASTRO\endcsname{\reviewed{\ensuremath{>0.99}}}
\expandafter\def\csname GW230920_064709_MBTAPASTRO\endcsname{\reviewed{0.03}}
\expandafter\def\csname GW230920_071124_MBTAPASTRO\endcsname{\reviewed{0.98}}
\expandafter\def\csname GW230922_020344_MBTAPASTRO\endcsname{\reviewed{\ensuremath{>0.99}}}
\expandafter\def\csname GW230922_040658_MBTAPASTRO\endcsname{\reviewed{\ensuremath{>0.99}}}
\expandafter\def\csname GW230924_124453_MBTAPASTRO\endcsname{\reviewed{\ensuremath{>0.99}}}
\expandafter\def\csname GW230925_143957_MBTAPASTRO\endcsname{\reviewed{0.55}}
\expandafter\def\csname GW230927_043729_MBTAPASTRO\endcsname{\reviewed{\ensuremath{>0.99}}}
\expandafter\def\csname GW230927_153832_MBTAPASTRO\endcsname{\reviewed{\ensuremath{>0.99}}}
\expandafter\def\csname GW230928_215827_MBTAPASTRO\endcsname{\reviewed{0.88}}
\expandafter\def\csname GW230930_110730_MBTAPASTRO\endcsname{\reviewed{0.89}}
\expandafter\def\csname GW231001_140220_MBTAPASTRO\endcsname{\reviewed{\ensuremath{>0.99}}}
\expandafter\def\csname GW231002_143916_MBTAPASTRO\endcsname{\reviewed{0.90}}
\expandafter\def\csname GW231004_232346_MBTAPASTRO\endcsname{\reviewed{\text{--}}}
\expandafter\def\csname GW231005_021030_MBTAPASTRO\endcsname{\reviewed{\ensuremath{>0.99}}}
\expandafter\def\csname GW231005_091549_MBTAPASTRO\endcsname{\reviewed{0.79}}
\expandafter\def\csname GW231005_144455_MBTAPASTRO\endcsname{\reviewed{\text{--}}}
\expandafter\def\csname GW231007_134720_MBTAPASTRO\endcsname{\reviewed{\text{--}}}
\expandafter\def\csname GW231008_142521_MBTAPASTRO\endcsname{\reviewed{0.86}}
\expandafter\def\csname GW231013_135504_MBTAPASTRO\endcsname{\reviewed{\text{--}}}
\expandafter\def\csname GW231014_040532_MBTAPASTRO\endcsname{\reviewed{0.88}}
\expandafter\def\csname GW231018_233037_MBTAPASTRO\endcsname{\reviewed{0.93}}
\expandafter\def\csname GW231020_142947_MBTAPASTRO\endcsname{\reviewed{\ensuremath{>0.99}}}
\expandafter\def\csname GW231024_023603_MBTAPASTRO\endcsname{\reviewed{\text{--}}}
\expandafter\def\csname GW231025_142306_MBTAPASTRO\endcsname{\reviewed{\text{--}}}
\expandafter\def\csname GW231026_130704_MBTAPASTRO\endcsname{\reviewed{0.02}}
\expandafter\def\csname GW231028_153006_MBTAPASTRO\endcsname{\reviewed{\ensuremath{>0.99}}}
\expandafter\def\csname GW231029_111508_MBTAPASTRO\endcsname{\reviewed{\text{--}}}
\expandafter\def\csname GW231102_052214_MBTAPASTRO\endcsname{\reviewed{0.72}}
\expandafter\def\csname GW231102_071736_MBTAPASTRO\endcsname{\reviewed{\ensuremath{>0.99}}}
\expandafter\def\csname GW231102_232433_MBTAPASTRO\endcsname{\reviewed{0.80}}
\expandafter\def\csname GW231104_133418_MBTAPASTRO\endcsname{\reviewed{\ensuremath{>0.99}}}
\expandafter\def\csname GW231108_125142_MBTAPASTRO\endcsname{\reviewed{\ensuremath{>0.99}}}
\expandafter\def\csname GW231110_040320_MBTAPASTRO\endcsname{\reviewed{\ensuremath{>0.99}}}
\expandafter\def\csname GW231113_062050_MBTAPASTRO\endcsname{\reviewed{0.05}}
\expandafter\def\csname GW231113_112825_MBTAPASTRO\endcsname{\reviewed{\text{--}}}
\expandafter\def\csname GW231113_122623_MBTAPASTRO\endcsname{\reviewed{0.16}}
\expandafter\def\csname GW231113_150041_MBTAPASTRO\endcsname{\reviewed{0.04}}
\expandafter\def\csname GW231113_200417_MBTAPASTRO\endcsname{\reviewed{\ensuremath{>0.99}}}
\expandafter\def\csname GW231114_043211_MBTAPASTRO\endcsname{\reviewed{\ensuremath{>0.99}}}
\expandafter\def\csname GW231118_005626_MBTAPASTRO\endcsname{\reviewed{\ensuremath{>0.99}}}
\expandafter\def\csname GW231118_071402_MBTAPASTRO\endcsname{\reviewed{0.93}}
\expandafter\def\csname GW231118_090602_MBTAPASTRO\endcsname{\reviewed{\ensuremath{>0.99}}}
\expandafter\def\csname GW231119_075248_MBTAPASTRO\endcsname{\reviewed{0.83}}
\expandafter\def\csname GW231120_022103_MBTAPASTRO\endcsname{\reviewed{0.45}}
\expandafter\def\csname GW231123_135430_MBTAPASTRO\endcsname{\reviewed{\ensuremath{>0.99}}}
\expandafter\def\csname GW231126_010928_MBTAPASTRO\endcsname{\reviewed{0.71}}
\expandafter\def\csname GW231127_061546_MBTAPASTRO\endcsname{\reviewed{0.16}}
\expandafter\def\csname GW231127_165300_MBTAPASTRO\endcsname{\reviewed{0.96}}
\expandafter\def\csname GW231129_081745_MBTAPASTRO\endcsname{\reviewed{0.80}}
\expandafter\def\csname GW231204_090648_MBTAPASTRO\endcsname{\reviewed{\text{--}}}
\expandafter\def\csname GW231206_010629_MBTAPASTRO\endcsname{\reviewed{0.58}}
\expandafter\def\csname GW231206_233134_MBTAPASTRO\endcsname{\reviewed{0.98}}
\expandafter\def\csname GW231206_233901_MBTAPASTRO\endcsname{\reviewed{\ensuremath{>0.99}}}
\expandafter\def\csname GW231213_111417_MBTAPASTRO\endcsname{\reviewed{\ensuremath{>0.99}}}
\expandafter\def\csname GW231220_173406_MBTAPASTRO\endcsname{\reviewed{\text{--}}}
\expandafter\def\csname GW231221_135041_MBTAPASTRO\endcsname{\reviewed{\ensuremath{<0.01}}}
\expandafter\def\csname GW231223_032836_MBTAPASTRO\endcsname{\reviewed{0.42}}
\expandafter\def\csname GW231223_075055_MBTAPASTRO\endcsname{\reviewed{0.85}}
\expandafter\def\csname GW231223_202619_MBTAPASTRO\endcsname{\reviewed{\text{--}}}
\expandafter\def\csname GW231224_024321_MBTAPASTRO\endcsname{\reviewed{\ensuremath{>0.99}}}
\expandafter\def\csname GW231226_101520_MBTAPASTRO\endcsname{\reviewed{\ensuremath{>0.99}}}
\expandafter\def\csname GW231230_170116_MBTAPASTRO\endcsname{\reviewed{\text{--}}}
\expandafter\def\csname GW231231_120147_MBTAPASTRO\endcsname{\reviewed{0.03}}
\expandafter\def\csname GW231231_154016_MBTAPASTRO\endcsname{\reviewed{\text{--}}}
\expandafter\def\csname GW240104_164932_MBTAPASTRO\endcsname{\reviewed{\text{--}}}
\expandafter\def\csname GW240105_151143_MBTAPASTRO\endcsname{\reviewed{\text{--}}}
\expandafter\def\csname GW240107_013215_MBTAPASTRO\endcsname{\reviewed{0.96}}
\expandafter\def\csname GW240109_050431_MBTAPASTRO\endcsname{\reviewed{\text{--}}}

\expandafter\def\csname GW230517_044807_MBTAMEETSPASTROTHRESH\endcsname{\reviewed{}}
\expandafter\def\csname GW230518_125908_MBTAMEETSPASTROTHRESH\endcsname{\reviewed{}}
\expandafter\def\csname GW230528_145129_MBTAMEETSPASTROTHRESH\endcsname{\reviewed{}}
\expandafter\def\csname GW230529_181500_MBTAMEETSPASTROTHRESH\endcsname{\reviewed{}}
\expandafter\def\csname GW230531_141100_MBTAMEETSPASTROTHRESH\endcsname{\reviewed{}}
\expandafter\def\csname GW230601_224134_MBTAMEETSPASTROTHRESH\endcsname{\reviewed{}}
\expandafter\def\csname GW230603_174756_MBTAMEETSPASTROTHRESH\endcsname{\reviewed{\it }}
\expandafter\def\csname GW230605_065343_MBTAMEETSPASTROTHRESH\endcsname{\reviewed{}}
\expandafter\def\csname GW230606_004305_MBTAMEETSPASTROTHRESH\endcsname{\reviewed{}}
\expandafter\def\csname GW230606_024545_MBTAMEETSPASTROTHRESH\endcsname{\reviewed{}}
\expandafter\def\csname GW230606_065320_MBTAMEETSPASTROTHRESH\endcsname{\reviewed{}}
\expandafter\def\csname GW230608_205047_MBTAMEETSPASTROTHRESH\endcsname{\reviewed{}}
\expandafter\def\csname GW230609_010824_MBTAMEETSPASTROTHRESH\endcsname{\reviewed{\it }}
\expandafter\def\csname GW230609_064958_MBTAMEETSPASTROTHRESH\endcsname{\reviewed{}}
\expandafter\def\csname GW230610_061439_MBTAMEETSPASTROTHRESH\endcsname{\reviewed{}}
\expandafter\def\csname GW230615_160825_MBTAMEETSPASTROTHRESH\endcsname{\reviewed{}}
\expandafter\def\csname GW230618_102550_MBTAMEETSPASTROTHRESH\endcsname{\reviewed{}}
\expandafter\def\csname GW230624_113103_MBTAMEETSPASTROTHRESH\endcsname{\reviewed{}}
\expandafter\def\csname GW230624_214944_MBTAMEETSPASTROTHRESH\endcsname{\reviewed{}}
\expandafter\def\csname GW230625_211655_MBTAMEETSPASTROTHRESH\endcsname{\reviewed{\it }}
\expandafter\def\csname GW230627_015337_MBTAMEETSPASTROTHRESH\endcsname{\reviewed{}}
\expandafter\def\csname GW230628_231200_MBTAMEETSPASTROTHRESH\endcsname{\reviewed{}}
\expandafter\def\csname GW230630_070659_MBTAMEETSPASTROTHRESH\endcsname{\reviewed{}}
\expandafter\def\csname GW230630_125806_MBTAMEETSPASTROTHRESH\endcsname{\reviewed{}}
\expandafter\def\csname GW230630_234532_MBTAMEETSPASTROTHRESH\endcsname{\reviewed{}}
\expandafter\def\csname GW230702_162025_MBTAMEETSPASTROTHRESH\endcsname{\reviewed{}}
\expandafter\def\csname GW230702_185453_MBTAMEETSPASTROTHRESH\endcsname{\reviewed{}}
\expandafter\def\csname GW230704_021211_MBTAMEETSPASTROTHRESH\endcsname{\reviewed{}}
\expandafter\def\csname GW230704_212616_MBTAMEETSPASTROTHRESH\endcsname{\reviewed{}}
\expandafter\def\csname GW230706_104333_MBTAMEETSPASTROTHRESH\endcsname{\reviewed{}}
\expandafter\def\csname GW230707_124047_MBTAMEETSPASTROTHRESH\endcsname{\reviewed{}}
\expandafter\def\csname GW230708_053705_MBTAMEETSPASTROTHRESH\endcsname{\reviewed{\it }}
\expandafter\def\csname GW230708_071859_MBTAMEETSPASTROTHRESH\endcsname{\reviewed{\it }}
\expandafter\def\csname GW230708_230935_MBTAMEETSPASTROTHRESH\endcsname{\reviewed{}}
\expandafter\def\csname GW230709_063445_MBTAMEETSPASTROTHRESH\endcsname{\reviewed{\it }}
\expandafter\def\csname GW230709_122727_MBTAMEETSPASTROTHRESH\endcsname{\reviewed{\it }}
\expandafter\def\csname GW230712_090405_MBTAMEETSPASTROTHRESH\endcsname{\reviewed{}}
\expandafter\def\csname GW230717_102139_MBTAMEETSPASTROTHRESH\endcsname{\reviewed{\it }}
\expandafter\def\csname GW230721_222634_MBTAMEETSPASTROTHRESH\endcsname{\reviewed{}}
\expandafter\def\csname GW230723_084820_MBTAMEETSPASTROTHRESH\endcsname{\reviewed{}}
\expandafter\def\csname GW230723_101834_MBTAMEETSPASTROTHRESH\endcsname{\reviewed{}}
\expandafter\def\csname GW230726_002940_MBTAMEETSPASTROTHRESH\endcsname{\reviewed{}}
\expandafter\def\csname GW230728_083628_MBTAMEETSPASTROTHRESH\endcsname{\reviewed{}}
\expandafter\def\csname GW230729_082317_MBTAMEETSPASTROTHRESH\endcsname{\reviewed{}}
\expandafter\def\csname GW230731_215307_MBTAMEETSPASTROTHRESH\endcsname{\reviewed{}}
\expandafter\def\csname GW230803_033412_MBTAMEETSPASTROTHRESH\endcsname{\reviewed{\it }}
\expandafter\def\csname GW230805_034249_MBTAMEETSPASTROTHRESH\endcsname{\reviewed{}}
\expandafter\def\csname GW230806_204041_MBTAMEETSPASTROTHRESH\endcsname{\reviewed{}}
\expandafter\def\csname GW230807_205045_MBTAMEETSPASTROTHRESH\endcsname{\reviewed{}}
\expandafter\def\csname GW230811_032116_MBTAMEETSPASTROTHRESH\endcsname{\reviewed{}}
\expandafter\def\csname GW230814_061920_MBTAMEETSPASTROTHRESH\endcsname{\reviewed{}}
\expandafter\def\csname GW230814_230901_MBTAMEETSPASTROTHRESH\endcsname{\reviewed{}}
\expandafter\def\csname GW230817_212349_MBTAMEETSPASTROTHRESH\endcsname{\reviewed{\it }}
\expandafter\def\csname GW230819_171910_MBTAMEETSPASTROTHRESH\endcsname{\reviewed{}}
\expandafter\def\csname GW230820_212515_MBTAMEETSPASTROTHRESH\endcsname{\reviewed{}}
\expandafter\def\csname GW230822_230337_MBTAMEETSPASTROTHRESH\endcsname{\reviewed{\it }}
\expandafter\def\csname GW230823_142524_MBTAMEETSPASTROTHRESH\endcsname{\reviewed{}}
\expandafter\def\csname GW230824_033047_MBTAMEETSPASTROTHRESH\endcsname{\reviewed{}}
\expandafter\def\csname GW230824_135331_MBTAMEETSPASTROTHRESH\endcsname{\reviewed{}}
\expandafter\def\csname GW230825_041334_MBTAMEETSPASTROTHRESH\endcsname{\reviewed{}}
\expandafter\def\csname GW230830_064744_MBTAMEETSPASTROTHRESH\endcsname{\reviewed{}}
\expandafter\def\csname GW230831_015414_MBTAMEETSPASTROTHRESH\endcsname{\reviewed{}}
\expandafter\def\csname GW230831_134621_MBTAMEETSPASTROTHRESH\endcsname{\reviewed{\it }}
\expandafter\def\csname GW230902_122814_MBTAMEETSPASTROTHRESH\endcsname{\reviewed{}}
\expandafter\def\csname GW230902_150325_MBTAMEETSPASTROTHRESH\endcsname{\reviewed{}}
\expandafter\def\csname GW230902_172430_MBTAMEETSPASTROTHRESH\endcsname{\reviewed{\it }}
\expandafter\def\csname GW230902_224555_MBTAMEETSPASTROTHRESH\endcsname{\reviewed{}}
\expandafter\def\csname GW230904_051013_MBTAMEETSPASTROTHRESH\endcsname{\reviewed{}}
\expandafter\def\csname GW230904_152545_MBTAMEETSPASTROTHRESH\endcsname{\reviewed{\it }}
\expandafter\def\csname GW230911_195324_MBTAMEETSPASTROTHRESH\endcsname{\reviewed{}}
\expandafter\def\csname GW230914_111401_MBTAMEETSPASTROTHRESH\endcsname{\reviewed{}}
\expandafter\def\csname GW230919_215712_MBTAMEETSPASTROTHRESH\endcsname{\reviewed{}}
\expandafter\def\csname GW230920_064709_MBTAMEETSPASTROTHRESH\endcsname{\reviewed{\it }}
\expandafter\def\csname GW230920_071124_MBTAMEETSPASTROTHRESH\endcsname{\reviewed{}}
\expandafter\def\csname GW230922_020344_MBTAMEETSPASTROTHRESH\endcsname{\reviewed{}}
\expandafter\def\csname GW230922_040658_MBTAMEETSPASTROTHRESH\endcsname{\reviewed{}}
\expandafter\def\csname GW230924_124453_MBTAMEETSPASTROTHRESH\endcsname{\reviewed{}}
\expandafter\def\csname GW230925_143957_MBTAMEETSPASTROTHRESH\endcsname{\reviewed{}}
\expandafter\def\csname GW230927_043729_MBTAMEETSPASTROTHRESH\endcsname{\reviewed{}}
\expandafter\def\csname GW230927_153832_MBTAMEETSPASTROTHRESH\endcsname{\reviewed{}}
\expandafter\def\csname GW230928_215827_MBTAMEETSPASTROTHRESH\endcsname{\reviewed{}}
\expandafter\def\csname GW230930_110730_MBTAMEETSPASTROTHRESH\endcsname{\reviewed{}}
\expandafter\def\csname GW231001_140220_MBTAMEETSPASTROTHRESH\endcsname{\reviewed{}}
\expandafter\def\csname GW231002_143916_MBTAMEETSPASTROTHRESH\endcsname{\reviewed{}}
\expandafter\def\csname GW231004_232346_MBTAMEETSPASTROTHRESH\endcsname{\reviewed{}}
\expandafter\def\csname GW231005_021030_MBTAMEETSPASTROTHRESH\endcsname{\reviewed{}}
\expandafter\def\csname GW231005_091549_MBTAMEETSPASTROTHRESH\endcsname{\reviewed{}}
\expandafter\def\csname GW231005_144455_MBTAMEETSPASTROTHRESH\endcsname{\reviewed{}}
\expandafter\def\csname GW231007_134720_MBTAMEETSPASTROTHRESH\endcsname{\reviewed{}}
\expandafter\def\csname GW231008_142521_MBTAMEETSPASTROTHRESH\endcsname{\reviewed{}}
\expandafter\def\csname GW231013_135504_MBTAMEETSPASTROTHRESH\endcsname{\reviewed{}}
\expandafter\def\csname GW231014_040532_MBTAMEETSPASTROTHRESH\endcsname{\reviewed{}}
\expandafter\def\csname GW231018_233037_MBTAMEETSPASTROTHRESH\endcsname{\reviewed{}}
\expandafter\def\csname GW231020_142947_MBTAMEETSPASTROTHRESH\endcsname{\reviewed{}}
\expandafter\def\csname GW231024_023603_MBTAMEETSPASTROTHRESH\endcsname{\reviewed{}}
\expandafter\def\csname GW231025_142306_MBTAMEETSPASTROTHRESH\endcsname{\reviewed{}}
\expandafter\def\csname GW231026_130704_MBTAMEETSPASTROTHRESH\endcsname{\reviewed{\it }}
\expandafter\def\csname GW231028_153006_MBTAMEETSPASTROTHRESH\endcsname{\reviewed{}}
\expandafter\def\csname GW231029_111508_MBTAMEETSPASTROTHRESH\endcsname{\reviewed{}}
\expandafter\def\csname GW231102_052214_MBTAMEETSPASTROTHRESH\endcsname{\reviewed{}}
\expandafter\def\csname GW231102_071736_MBTAMEETSPASTROTHRESH\endcsname{\reviewed{}}
\expandafter\def\csname GW231102_232433_MBTAMEETSPASTROTHRESH\endcsname{\reviewed{}}
\expandafter\def\csname GW231104_133418_MBTAMEETSPASTROTHRESH\endcsname{\reviewed{}}
\expandafter\def\csname GW231108_125142_MBTAMEETSPASTROTHRESH\endcsname{\reviewed{}}
\expandafter\def\csname GW231110_040320_MBTAMEETSPASTROTHRESH\endcsname{\reviewed{}}
\expandafter\def\csname GW231113_062050_MBTAMEETSPASTROTHRESH\endcsname{\reviewed{\it }}
\expandafter\def\csname GW231113_112825_MBTAMEETSPASTROTHRESH\endcsname{\reviewed{}}
\expandafter\def\csname GW231113_122623_MBTAMEETSPASTROTHRESH\endcsname{\reviewed{\it }}
\expandafter\def\csname GW231113_150041_MBTAMEETSPASTROTHRESH\endcsname{\reviewed{\it }}
\expandafter\def\csname GW231113_200417_MBTAMEETSPASTROTHRESH\endcsname{\reviewed{}}
\expandafter\def\csname GW231114_043211_MBTAMEETSPASTROTHRESH\endcsname{\reviewed{}}
\expandafter\def\csname GW231118_005626_MBTAMEETSPASTROTHRESH\endcsname{\reviewed{}}
\expandafter\def\csname GW231118_071402_MBTAMEETSPASTROTHRESH\endcsname{\reviewed{}}
\expandafter\def\csname GW231118_090602_MBTAMEETSPASTROTHRESH\endcsname{\reviewed{}}
\expandafter\def\csname GW231119_075248_MBTAMEETSPASTROTHRESH\endcsname{\reviewed{}}
\expandafter\def\csname GW231120_022103_MBTAMEETSPASTROTHRESH\endcsname{\reviewed{\it }}
\expandafter\def\csname GW231123_135430_MBTAMEETSPASTROTHRESH\endcsname{\reviewed{}}
\expandafter\def\csname GW231126_010928_MBTAMEETSPASTROTHRESH\endcsname{\reviewed{}}
\expandafter\def\csname GW231127_061546_MBTAMEETSPASTROTHRESH\endcsname{\reviewed{\it }}
\expandafter\def\csname GW231127_165300_MBTAMEETSPASTROTHRESH\endcsname{\reviewed{}}
\expandafter\def\csname GW231129_081745_MBTAMEETSPASTROTHRESH\endcsname{\reviewed{}}
\expandafter\def\csname GW231204_090648_MBTAMEETSPASTROTHRESH\endcsname{\reviewed{}}
\expandafter\def\csname GW231206_010629_MBTAMEETSPASTROTHRESH\endcsname{\reviewed{}}
\expandafter\def\csname GW231206_233134_MBTAMEETSPASTROTHRESH\endcsname{\reviewed{}}
\expandafter\def\csname GW231206_233901_MBTAMEETSPASTROTHRESH\endcsname{\reviewed{}}
\expandafter\def\csname GW231213_111417_MBTAMEETSPASTROTHRESH\endcsname{\reviewed{}}
\expandafter\def\csname GW231220_173406_MBTAMEETSPASTROTHRESH\endcsname{\reviewed{}}
\expandafter\def\csname GW231221_135041_MBTAMEETSPASTROTHRESH\endcsname{\reviewed{\it }}
\expandafter\def\csname GW231223_032836_MBTAMEETSPASTROTHRESH\endcsname{\reviewed{\it }}
\expandafter\def\csname GW231223_075055_MBTAMEETSPASTROTHRESH\endcsname{\reviewed{}}
\expandafter\def\csname GW231223_202619_MBTAMEETSPASTROTHRESH\endcsname{\reviewed{}}
\expandafter\def\csname GW231224_024321_MBTAMEETSPASTROTHRESH\endcsname{\reviewed{}}
\expandafter\def\csname GW231226_101520_MBTAMEETSPASTROTHRESH\endcsname{\reviewed{}}
\expandafter\def\csname GW231230_170116_MBTAMEETSPASTROTHRESH\endcsname{\reviewed{}}
\expandafter\def\csname GW231231_120147_MBTAMEETSPASTROTHRESH\endcsname{\reviewed{\it }}
\expandafter\def\csname GW231231_154016_MBTAMEETSPASTROTHRESH\endcsname{\reviewed{}}
\expandafter\def\csname GW240104_164932_MBTAMEETSPASTROTHRESH\endcsname{\reviewed{}}
\expandafter\def\csname GW240105_151143_MBTAMEETSPASTROTHRESH\endcsname{\reviewed{}}
\expandafter\def\csname GW240107_013215_MBTAMEETSPASTROTHRESH\endcsname{\reviewed{}}
\expandafter\def\csname GW240109_050431_MBTAMEETSPASTROTHRESH\endcsname{\reviewed{}}

\expandafter\def\csname GW230517_044807_MBTAPBBH\endcsname{\reviewed{\text{--}}}
\expandafter\def\csname GW230518_125908_MBTAPBBH\endcsname{\reviewed{0.25}}
\expandafter\def\csname GW230528_145129_MBTAPBBH\endcsname{\reviewed{\text{--}}}
\expandafter\def\csname GW230529_181500_MBTAPBBH\endcsname{\reviewed{\ensuremath{<0.01}}}
\expandafter\def\csname GW230531_141100_MBTAPBBH\endcsname{\reviewed{\text{--}}}
\expandafter\def\csname GW230601_224134_MBTAPBBH\endcsname{\reviewed{\ensuremath{>0.99}}}
\expandafter\def\csname GW230603_174756_MBTAPBBH\endcsname{\reviewed{0.03}}
\expandafter\def\csname GW230605_065343_MBTAPBBH\endcsname{\reviewed{\ensuremath{>0.99}}}
\expandafter\def\csname GW230606_004305_MBTAPBBH\endcsname{\reviewed{0.83}}
\expandafter\def\csname GW230606_024545_MBTAPBBH\endcsname{\reviewed{\text{--}}}
\expandafter\def\csname GW230606_065320_MBTAPBBH\endcsname{\reviewed{\text{--}}}
\expandafter\def\csname GW230608_205047_MBTAPBBH\endcsname{\reviewed{0.96}}
\expandafter\def\csname GW230609_010824_MBTAPBBH\endcsname{\reviewed{0.40}}
\expandafter\def\csname GW230609_064958_MBTAPBBH\endcsname{\reviewed{0.73}}
\expandafter\def\csname GW230610_061439_MBTAPBBH\endcsname{\reviewed{\text{--}}}
\expandafter\def\csname GW230615_160825_MBTAPBBH\endcsname{\reviewed{\text{--}}}
\expandafter\def\csname GW230618_102550_MBTAPBBH\endcsname{\reviewed{\text{--}}}
\expandafter\def\csname GW230624_113103_MBTAPBBH\endcsname{\reviewed{\ensuremath{>0.99}}}
\expandafter\def\csname GW230624_214944_MBTAPBBH\endcsname{\reviewed{\text{--}}}
\expandafter\def\csname GW230625_211655_MBTAPBBH\endcsname{\reviewed{0.02}}
\expandafter\def\csname GW230627_015337_MBTAPBBH\endcsname{\reviewed{0.99}}
\expandafter\def\csname GW230628_231200_MBTAPBBH\endcsname{\reviewed{\ensuremath{>0.99}}}
\expandafter\def\csname GW230630_070659_MBTAPBBH\endcsname{\reviewed{\text{--}}}
\expandafter\def\csname GW230630_125806_MBTAPBBH\endcsname{\reviewed{0.87}}
\expandafter\def\csname GW230630_234532_MBTAPBBH\endcsname{\reviewed{\ensuremath{>0.99}}}
\expandafter\def\csname GW230702_162025_MBTAPBBH\endcsname{\reviewed{0.60}}
\expandafter\def\csname GW230702_185453_MBTAPBBH\endcsname{\reviewed{0.97}}
\expandafter\def\csname GW230704_021211_MBTAPBBH\endcsname{\reviewed{0.78}}
\expandafter\def\csname GW230704_212616_MBTAPBBH\endcsname{\reviewed{0.93}}
\expandafter\def\csname GW230706_104333_MBTAPBBH\endcsname{\reviewed{\text{--}}}
\expandafter\def\csname GW230707_124047_MBTAPBBH\endcsname{\reviewed{0.99}}
\expandafter\def\csname GW230708_053705_MBTAPBBH\endcsname{\reviewed{0.15}}
\expandafter\def\csname GW230708_071859_MBTAPBBH\endcsname{\reviewed{0.10}}
\expandafter\def\csname GW230708_230935_MBTAPBBH\endcsname{\reviewed{0.96}}
\expandafter\def\csname GW230709_063445_MBTAPBBH\endcsname{\reviewed{0.08}}
\expandafter\def\csname GW230709_122727_MBTAPBBH\endcsname{\reviewed{0.48}}
\expandafter\def\csname GW230712_090405_MBTAPBBH\endcsname{\reviewed{\text{--}}}
\expandafter\def\csname GW230717_102139_MBTAPBBH\endcsname{\reviewed{0.12}}
\expandafter\def\csname GW230721_222634_MBTAPBBH\endcsname{\reviewed{0.73}}
\expandafter\def\csname GW230723_084820_MBTAPBBH\endcsname{\reviewed{\text{--}}}
\expandafter\def\csname GW230723_101834_MBTAPBBH\endcsname{\reviewed{\ensuremath{>0.99}}}
\expandafter\def\csname GW230726_002940_MBTAPBBH\endcsname{\reviewed{\text{--}}}
\expandafter\def\csname GW230728_083628_MBTAPBBH\endcsname{\reviewed{\text{--}}}
\expandafter\def\csname GW230729_082317_MBTAPBBH\endcsname{\reviewed{\text{--}}}
\expandafter\def\csname GW230731_215307_MBTAPBBH\endcsname{\reviewed{\ensuremath{>0.99}}}
\expandafter\def\csname GW230803_033412_MBTAPBBH\endcsname{\reviewed{0.35}}
\expandafter\def\csname GW230805_034249_MBTAPBBH\endcsname{\reviewed{0.62}}
\expandafter\def\csname GW230806_204041_MBTAPBBH\endcsname{\reviewed{0.97}}
\expandafter\def\csname GW230807_205045_MBTAPBBH\endcsname{\reviewed{\text{--}}}
\expandafter\def\csname GW230811_032116_MBTAPBBH\endcsname{\reviewed{\ensuremath{>0.99}}}
\expandafter\def\csname GW230814_061920_MBTAPBBH\endcsname{\reviewed{\ensuremath{>0.99}}}
\expandafter\def\csname GW230814_230901_MBTAPBBH\endcsname{\reviewed{\text{--}}}
\expandafter\def\csname GW230817_212349_MBTAPBBH\endcsname{\reviewed{\ensuremath{<0.01}}}
\expandafter\def\csname GW230819_171910_MBTAPBBH\endcsname{\reviewed{\text{--}}}
\expandafter\def\csname GW230820_212515_MBTAPBBH\endcsname{\reviewed{0.96}}
\expandafter\def\csname GW230822_230337_MBTAPBBH\endcsname{\reviewed{0.08}}
\expandafter\def\csname GW230823_142524_MBTAPBBH\endcsname{\reviewed{0.86}}
\expandafter\def\csname GW230824_033047_MBTAPBBH\endcsname{\reviewed{\ensuremath{>0.99}}}
\expandafter\def\csname GW230824_135331_MBTAPBBH\endcsname{\reviewed{\text{--}}}
\expandafter\def\csname GW230825_041334_MBTAPBBH\endcsname{\reviewed{0.84}}
\expandafter\def\csname GW230830_064744_MBTAPBBH\endcsname{\reviewed{\text{--}}}
\expandafter\def\csname GW230831_015414_MBTAPBBH\endcsname{\reviewed{0.87}}
\expandafter\def\csname GW230831_134621_MBTAPBBH\endcsname{\reviewed{0.34}}
\expandafter\def\csname GW230902_122814_MBTAPBBH\endcsname{\reviewed{0.84}}
\expandafter\def\csname GW230902_150325_MBTAPBBH\endcsname{\reviewed{\text{--}}}
\expandafter\def\csname GW230902_172430_MBTAPBBH\endcsname{\reviewed{0.07}}
\expandafter\def\csname GW230902_224555_MBTAPBBH\endcsname{\reviewed{\text{--}}}
\expandafter\def\csname GW230904_051013_MBTAPBBH\endcsname{\reviewed{\ensuremath{>0.99}}}
\expandafter\def\csname GW230904_152545_MBTAPBBH\endcsname{\reviewed{0.03}}
\expandafter\def\csname GW230911_195324_MBTAPBBH\endcsname{\reviewed{\text{--}}}
\expandafter\def\csname GW230914_111401_MBTAPBBH\endcsname{\reviewed{\ensuremath{>0.99}}}
\expandafter\def\csname GW230919_215712_MBTAPBBH\endcsname{\reviewed{\ensuremath{>0.99}}}
\expandafter\def\csname GW230920_064709_MBTAPBBH\endcsname{\reviewed{0.03}}
\expandafter\def\csname GW230920_071124_MBTAPBBH\endcsname{\reviewed{0.98}}
\expandafter\def\csname GW230922_020344_MBTAPBBH\endcsname{\reviewed{\ensuremath{>0.99}}}
\expandafter\def\csname GW230922_040658_MBTAPBBH\endcsname{\reviewed{\ensuremath{>0.99}}}
\expandafter\def\csname GW230924_124453_MBTAPBBH\endcsname{\reviewed{\ensuremath{>0.99}}}
\expandafter\def\csname GW230925_143957_MBTAPBBH\endcsname{\reviewed{0.55}}
\expandafter\def\csname GW230927_043729_MBTAPBBH\endcsname{\reviewed{\ensuremath{>0.99}}}
\expandafter\def\csname GW230927_153832_MBTAPBBH\endcsname{\reviewed{\ensuremath{>0.99}}}
\expandafter\def\csname GW230928_215827_MBTAPBBH\endcsname{\reviewed{0.88}}
\expandafter\def\csname GW230930_110730_MBTAPBBH\endcsname{\reviewed{0.89}}
\expandafter\def\csname GW231001_140220_MBTAPBBH\endcsname{\reviewed{\ensuremath{>0.99}}}
\expandafter\def\csname GW231002_143916_MBTAPBBH\endcsname{\reviewed{0.90}}
\expandafter\def\csname GW231004_232346_MBTAPBBH\endcsname{\reviewed{\text{--}}}
\expandafter\def\csname GW231005_021030_MBTAPBBH\endcsname{\reviewed{\ensuremath{>0.99}}}
\expandafter\def\csname GW231005_091549_MBTAPBBH\endcsname{\reviewed{0.79}}
\expandafter\def\csname GW231005_144455_MBTAPBBH\endcsname{\reviewed{\text{--}}}
\expandafter\def\csname GW231007_134720_MBTAPBBH\endcsname{\reviewed{\text{--}}}
\expandafter\def\csname GW231008_142521_MBTAPBBH\endcsname{\reviewed{0.86}}
\expandafter\def\csname GW231013_135504_MBTAPBBH\endcsname{\reviewed{\text{--}}}
\expandafter\def\csname GW231014_040532_MBTAPBBH\endcsname{\reviewed{0.88}}
\expandafter\def\csname GW231018_233037_MBTAPBBH\endcsname{\reviewed{0.93}}
\expandafter\def\csname GW231020_142947_MBTAPBBH\endcsname{\reviewed{\ensuremath{>0.99}}}
\expandafter\def\csname GW231024_023603_MBTAPBBH\endcsname{\reviewed{\text{--}}}
\expandafter\def\csname GW231025_142306_MBTAPBBH\endcsname{\reviewed{\text{--}}}
\expandafter\def\csname GW231026_130704_MBTAPBBH\endcsname{\reviewed{0.02}}
\expandafter\def\csname GW231028_153006_MBTAPBBH\endcsname{\reviewed{\ensuremath{>0.99}}}
\expandafter\def\csname GW231029_111508_MBTAPBBH\endcsname{\reviewed{\text{--}}}
\expandafter\def\csname GW231102_052214_MBTAPBBH\endcsname{\reviewed{0.72}}
\expandafter\def\csname GW231102_071736_MBTAPBBH\endcsname{\reviewed{\ensuremath{>0.99}}}
\expandafter\def\csname GW231102_232433_MBTAPBBH\endcsname{\reviewed{0.80}}
\expandafter\def\csname GW231104_133418_MBTAPBBH\endcsname{\reviewed{\ensuremath{>0.99}}}
\expandafter\def\csname GW231108_125142_MBTAPBBH\endcsname{\reviewed{\ensuremath{>0.99}}}
\expandafter\def\csname GW231110_040320_MBTAPBBH\endcsname{\reviewed{\ensuremath{>0.99}}}
\expandafter\def\csname GW231113_062050_MBTAPBBH\endcsname{\reviewed{0.05}}
\expandafter\def\csname GW231113_112825_MBTAPBBH\endcsname{\reviewed{\text{--}}}
\expandafter\def\csname GW231113_122623_MBTAPBBH\endcsname{\reviewed{0.16}}
\expandafter\def\csname GW231113_150041_MBTAPBBH\endcsname{\reviewed{0.04}}
\expandafter\def\csname GW231113_200417_MBTAPBBH\endcsname{\reviewed{\ensuremath{>0.99}}}
\expandafter\def\csname GW231114_043211_MBTAPBBH\endcsname{\reviewed{\ensuremath{>0.99}}}
\expandafter\def\csname GW231118_005626_MBTAPBBH\endcsname{\reviewed{\ensuremath{>0.99}}}
\expandafter\def\csname GW231118_071402_MBTAPBBH\endcsname{\reviewed{0.93}}
\expandafter\def\csname GW231118_090602_MBTAPBBH\endcsname{\reviewed{\ensuremath{>0.99}}}
\expandafter\def\csname GW231119_075248_MBTAPBBH\endcsname{\reviewed{0.83}}
\expandafter\def\csname GW231120_022103_MBTAPBBH\endcsname{\reviewed{0.45}}
\expandafter\def\csname GW231123_135430_MBTAPBBH\endcsname{\reviewed{\ensuremath{>0.99}}}
\expandafter\def\csname GW231126_010928_MBTAPBBH\endcsname{\reviewed{0.71}}
\expandafter\def\csname GW231127_061546_MBTAPBBH\endcsname{\reviewed{0.16}}
\expandafter\def\csname GW231127_165300_MBTAPBBH\endcsname{\reviewed{0.96}}
\expandafter\def\csname GW231129_081745_MBTAPBBH\endcsname{\reviewed{0.80}}
\expandafter\def\csname GW231204_090648_MBTAPBBH\endcsname{\reviewed{\text{--}}}
\expandafter\def\csname GW231206_010629_MBTAPBBH\endcsname{\reviewed{0.58}}
\expandafter\def\csname GW231206_233134_MBTAPBBH\endcsname{\reviewed{0.98}}
\expandafter\def\csname GW231206_233901_MBTAPBBH\endcsname{\reviewed{\ensuremath{>0.99}}}
\expandafter\def\csname GW231213_111417_MBTAPBBH\endcsname{\reviewed{\ensuremath{>0.99}}}
\expandafter\def\csname GW231220_173406_MBTAPBBH\endcsname{\reviewed{\text{--}}}
\expandafter\def\csname GW231221_135041_MBTAPBBH\endcsname{\reviewed{\ensuremath{<0.01}}}
\expandafter\def\csname GW231223_032836_MBTAPBBH\endcsname{\reviewed{0.42}}
\expandafter\def\csname GW231223_075055_MBTAPBBH\endcsname{\reviewed{0.85}}
\expandafter\def\csname GW231223_202619_MBTAPBBH\endcsname{\reviewed{\text{--}}}
\expandafter\def\csname GW231224_024321_MBTAPBBH\endcsname{\reviewed{\ensuremath{>0.99}}}
\expandafter\def\csname GW231226_101520_MBTAPBBH\endcsname{\reviewed{\ensuremath{>0.99}}}
\expandafter\def\csname GW231230_170116_MBTAPBBH\endcsname{\reviewed{\text{--}}}
\expandafter\def\csname GW231231_120147_MBTAPBBH\endcsname{\reviewed{0.03}}
\expandafter\def\csname GW231231_154016_MBTAPBBH\endcsname{\reviewed{\text{--}}}
\expandafter\def\csname GW240104_164932_MBTAPBBH\endcsname{\reviewed{\text{--}}}
\expandafter\def\csname GW240105_151143_MBTAPBBH\endcsname{\reviewed{\text{--}}}
\expandafter\def\csname GW240107_013215_MBTAPBBH\endcsname{\reviewed{0.96}}
\expandafter\def\csname GW240109_050431_MBTAPBBH\endcsname{\reviewed{\text{--}}}

\expandafter\def\csname GW230517_044807_MBTAPBNS\endcsname{\reviewed{\text{--}}}
\expandafter\def\csname GW230518_125908_MBTAPBNS\endcsname{\reviewed{\ensuremath{<0.01}}}
\expandafter\def\csname GW230528_145129_MBTAPBNS\endcsname{\reviewed{\text{--}}}
\expandafter\def\csname GW230529_181500_MBTAPBNS\endcsname{\reviewed{0.79}}
\expandafter\def\csname GW230531_141100_MBTAPBNS\endcsname{\reviewed{\text{--}}}
\expandafter\def\csname GW230601_224134_MBTAPBNS\endcsname{\reviewed{\ensuremath{<0.01}}}
\expandafter\def\csname GW230603_174756_MBTAPBNS\endcsname{\reviewed{\ensuremath{<0.01}}}
\expandafter\def\csname GW230605_065343_MBTAPBNS\endcsname{\reviewed{\ensuremath{<0.01}}}
\expandafter\def\csname GW230606_004305_MBTAPBNS\endcsname{\reviewed{\ensuremath{<0.01}}}
\expandafter\def\csname GW230606_024545_MBTAPBNS\endcsname{\reviewed{\text{--}}}
\expandafter\def\csname GW230606_065320_MBTAPBNS\endcsname{\reviewed{\text{--}}}
\expandafter\def\csname GW230608_205047_MBTAPBNS\endcsname{\reviewed{\ensuremath{<0.01}}}
\expandafter\def\csname GW230609_010824_MBTAPBNS\endcsname{\reviewed{\ensuremath{<0.01}}}
\expandafter\def\csname GW230609_064958_MBTAPBNS\endcsname{\reviewed{\ensuremath{<0.01}}}
\expandafter\def\csname GW230610_061439_MBTAPBNS\endcsname{\reviewed{\text{--}}}
\expandafter\def\csname GW230615_160825_MBTAPBNS\endcsname{\reviewed{\text{--}}}
\expandafter\def\csname GW230618_102550_MBTAPBNS\endcsname{\reviewed{\text{--}}}
\expandafter\def\csname GW230624_113103_MBTAPBNS\endcsname{\reviewed{\ensuremath{<0.01}}}
\expandafter\def\csname GW230624_214944_MBTAPBNS\endcsname{\reviewed{\text{--}}}
\expandafter\def\csname GW230625_211655_MBTAPBNS\endcsname{\reviewed{\ensuremath{<0.01}}}
\expandafter\def\csname GW230627_015337_MBTAPBNS\endcsname{\reviewed{\ensuremath{<0.01}}}
\expandafter\def\csname GW230628_231200_MBTAPBNS\endcsname{\reviewed{\ensuremath{<0.01}}}
\expandafter\def\csname GW230630_070659_MBTAPBNS\endcsname{\reviewed{\text{--}}}
\expandafter\def\csname GW230630_125806_MBTAPBNS\endcsname{\reviewed{\ensuremath{<0.01}}}
\expandafter\def\csname GW230630_234532_MBTAPBNS\endcsname{\reviewed{\ensuremath{<0.01}}}
\expandafter\def\csname GW230702_162025_MBTAPBNS\endcsname{\reviewed{\ensuremath{<0.01}}}
\expandafter\def\csname GW230702_185453_MBTAPBNS\endcsname{\reviewed{\ensuremath{<0.01}}}
\expandafter\def\csname GW230704_021211_MBTAPBNS\endcsname{\reviewed{\ensuremath{<0.01}}}
\expandafter\def\csname GW230704_212616_MBTAPBNS\endcsname{\reviewed{\ensuremath{<0.01}}}
\expandafter\def\csname GW230706_104333_MBTAPBNS\endcsname{\reviewed{\text{--}}}
\expandafter\def\csname GW230707_124047_MBTAPBNS\endcsname{\reviewed{\ensuremath{<0.01}}}
\expandafter\def\csname GW230708_053705_MBTAPBNS\endcsname{\reviewed{\ensuremath{<0.01}}}
\expandafter\def\csname GW230708_071859_MBTAPBNS\endcsname{\reviewed{\ensuremath{<0.01}}}
\expandafter\def\csname GW230708_230935_MBTAPBNS\endcsname{\reviewed{\ensuremath{<0.01}}}
\expandafter\def\csname GW230709_063445_MBTAPBNS\endcsname{\reviewed{\ensuremath{<0.01}}}
\expandafter\def\csname GW230709_122727_MBTAPBNS\endcsname{\reviewed{\ensuremath{<0.01}}}
\expandafter\def\csname GW230712_090405_MBTAPBNS\endcsname{\reviewed{\text{--}}}
\expandafter\def\csname GW230717_102139_MBTAPBNS\endcsname{\reviewed{\ensuremath{<0.01}}}
\expandafter\def\csname GW230721_222634_MBTAPBNS\endcsname{\reviewed{\ensuremath{<0.01}}}
\expandafter\def\csname GW230723_084820_MBTAPBNS\endcsname{\reviewed{\text{--}}}
\expandafter\def\csname GW230723_101834_MBTAPBNS\endcsname{\reviewed{\ensuremath{<0.01}}}
\expandafter\def\csname GW230726_002940_MBTAPBNS\endcsname{\reviewed{\text{--}}}
\expandafter\def\csname GW230728_083628_MBTAPBNS\endcsname{\reviewed{\text{--}}}
\expandafter\def\csname GW230729_082317_MBTAPBNS\endcsname{\reviewed{\text{--}}}
\expandafter\def\csname GW230731_215307_MBTAPBNS\endcsname{\reviewed{\ensuremath{<0.01}}}
\expandafter\def\csname GW230803_033412_MBTAPBNS\endcsname{\reviewed{\ensuremath{<0.01}}}
\expandafter\def\csname GW230805_034249_MBTAPBNS\endcsname{\reviewed{\ensuremath{<0.01}}}
\expandafter\def\csname GW230806_204041_MBTAPBNS\endcsname{\reviewed{\ensuremath{<0.01}}}
\expandafter\def\csname GW230807_205045_MBTAPBNS\endcsname{\reviewed{\text{--}}}
\expandafter\def\csname GW230811_032116_MBTAPBNS\endcsname{\reviewed{\ensuremath{<0.01}}}
\expandafter\def\csname GW230814_061920_MBTAPBNS\endcsname{\reviewed{\ensuremath{<0.01}}}
\expandafter\def\csname GW230814_230901_MBTAPBNS\endcsname{\reviewed{\text{--}}}
\expandafter\def\csname GW230817_212349_MBTAPBNS\endcsname{\reviewed{\ensuremath{<0.01}}}
\expandafter\def\csname GW230819_171910_MBTAPBNS\endcsname{\reviewed{\text{--}}}
\expandafter\def\csname GW230820_212515_MBTAPBNS\endcsname{\reviewed{\ensuremath{<0.01}}}
\expandafter\def\csname GW230822_230337_MBTAPBNS\endcsname{\reviewed{\ensuremath{<0.01}}}
\expandafter\def\csname GW230823_142524_MBTAPBNS\endcsname{\reviewed{\ensuremath{<0.01}}}
\expandafter\def\csname GW230824_033047_MBTAPBNS\endcsname{\reviewed{\ensuremath{<0.01}}}
\expandafter\def\csname GW230824_135331_MBTAPBNS\endcsname{\reviewed{\text{--}}}
\expandafter\def\csname GW230825_041334_MBTAPBNS\endcsname{\reviewed{\ensuremath{<0.01}}}
\expandafter\def\csname GW230830_064744_MBTAPBNS\endcsname{\reviewed{\text{--}}}
\expandafter\def\csname GW230831_015414_MBTAPBNS\endcsname{\reviewed{\ensuremath{<0.01}}}
\expandafter\def\csname GW230831_134621_MBTAPBNS\endcsname{\reviewed{\ensuremath{<0.01}}}
\expandafter\def\csname GW230902_122814_MBTAPBNS\endcsname{\reviewed{\ensuremath{<0.01}}}
\expandafter\def\csname GW230902_150325_MBTAPBNS\endcsname{\reviewed{\text{--}}}
\expandafter\def\csname GW230902_172430_MBTAPBNS\endcsname{\reviewed{\ensuremath{<0.01}}}
\expandafter\def\csname GW230902_224555_MBTAPBNS\endcsname{\reviewed{\text{--}}}
\expandafter\def\csname GW230904_051013_MBTAPBNS\endcsname{\reviewed{\ensuremath{<0.01}}}
\expandafter\def\csname GW230904_152545_MBTAPBNS\endcsname{\reviewed{0.02}}
\expandafter\def\csname GW230911_195324_MBTAPBNS\endcsname{\reviewed{\text{--}}}
\expandafter\def\csname GW230914_111401_MBTAPBNS\endcsname{\reviewed{\ensuremath{<0.01}}}
\expandafter\def\csname GW230919_215712_MBTAPBNS\endcsname{\reviewed{\ensuremath{<0.01}}}
\expandafter\def\csname GW230920_064709_MBTAPBNS\endcsname{\reviewed{\ensuremath{<0.01}}}
\expandafter\def\csname GW230920_071124_MBTAPBNS\endcsname{\reviewed{\ensuremath{<0.01}}}
\expandafter\def\csname GW230922_020344_MBTAPBNS\endcsname{\reviewed{\ensuremath{<0.01}}}
\expandafter\def\csname GW230922_040658_MBTAPBNS\endcsname{\reviewed{\ensuremath{<0.01}}}
\expandafter\def\csname GW230924_124453_MBTAPBNS\endcsname{\reviewed{\ensuremath{<0.01}}}
\expandafter\def\csname GW230925_143957_MBTAPBNS\endcsname{\reviewed{\ensuremath{<0.01}}}
\expandafter\def\csname GW230927_043729_MBTAPBNS\endcsname{\reviewed{\ensuremath{<0.01}}}
\expandafter\def\csname GW230927_153832_MBTAPBNS\endcsname{\reviewed{\ensuremath{<0.01}}}
\expandafter\def\csname GW230928_215827_MBTAPBNS\endcsname{\reviewed{\ensuremath{<0.01}}}
\expandafter\def\csname GW230930_110730_MBTAPBNS\endcsname{\reviewed{\ensuremath{<0.01}}}
\expandafter\def\csname GW231001_140220_MBTAPBNS\endcsname{\reviewed{\ensuremath{<0.01}}}
\expandafter\def\csname GW231002_143916_MBTAPBNS\endcsname{\reviewed{\ensuremath{<0.01}}}
\expandafter\def\csname GW231004_232346_MBTAPBNS\endcsname{\reviewed{\text{--}}}
\expandafter\def\csname GW231005_021030_MBTAPBNS\endcsname{\reviewed{\ensuremath{<0.01}}}
\expandafter\def\csname GW231005_091549_MBTAPBNS\endcsname{\reviewed{\ensuremath{<0.01}}}
\expandafter\def\csname GW231005_144455_MBTAPBNS\endcsname{\reviewed{\text{--}}}
\expandafter\def\csname GW231007_134720_MBTAPBNS\endcsname{\reviewed{\text{--}}}
\expandafter\def\csname GW231008_142521_MBTAPBNS\endcsname{\reviewed{\ensuremath{<0.01}}}
\expandafter\def\csname GW231013_135504_MBTAPBNS\endcsname{\reviewed{\text{--}}}
\expandafter\def\csname GW231014_040532_MBTAPBNS\endcsname{\reviewed{\ensuremath{<0.01}}}
\expandafter\def\csname GW231018_233037_MBTAPBNS\endcsname{\reviewed{\ensuremath{<0.01}}}
\expandafter\def\csname GW231020_142947_MBTAPBNS\endcsname{\reviewed{\ensuremath{<0.01}}}
\expandafter\def\csname GW231024_023603_MBTAPBNS\endcsname{\reviewed{\text{--}}}
\expandafter\def\csname GW231025_142306_MBTAPBNS\endcsname{\reviewed{\text{--}}}
\expandafter\def\csname GW231026_130704_MBTAPBNS\endcsname{\reviewed{\ensuremath{<0.01}}}
\expandafter\def\csname GW231028_153006_MBTAPBNS\endcsname{\reviewed{\ensuremath{<0.01}}}
\expandafter\def\csname GW231029_111508_MBTAPBNS\endcsname{\reviewed{\text{--}}}
\expandafter\def\csname GW231102_052214_MBTAPBNS\endcsname{\reviewed{\ensuremath{<0.01}}}
\expandafter\def\csname GW231102_071736_MBTAPBNS\endcsname{\reviewed{\ensuremath{<0.01}}}
\expandafter\def\csname GW231102_232433_MBTAPBNS\endcsname{\reviewed{\ensuremath{<0.01}}}
\expandafter\def\csname GW231104_133418_MBTAPBNS\endcsname{\reviewed{\ensuremath{<0.01}}}
\expandafter\def\csname GW231108_125142_MBTAPBNS\endcsname{\reviewed{\ensuremath{<0.01}}}
\expandafter\def\csname GW231110_040320_MBTAPBNS\endcsname{\reviewed{\ensuremath{<0.01}}}
\expandafter\def\csname GW231113_062050_MBTAPBNS\endcsname{\reviewed{\ensuremath{<0.01}}}
\expandafter\def\csname GW231113_112825_MBTAPBNS\endcsname{\reviewed{\text{--}}}
\expandafter\def\csname GW231113_122623_MBTAPBNS\endcsname{\reviewed{\ensuremath{<0.01}}}
\expandafter\def\csname GW231113_150041_MBTAPBNS\endcsname{\reviewed{\ensuremath{<0.01}}}
\expandafter\def\csname GW231113_200417_MBTAPBNS\endcsname{\reviewed{\ensuremath{<0.01}}}
\expandafter\def\csname GW231114_043211_MBTAPBNS\endcsname{\reviewed{\ensuremath{<0.01}}}
\expandafter\def\csname GW231118_005626_MBTAPBNS\endcsname{\reviewed{\ensuremath{<0.01}}}
\expandafter\def\csname GW231118_071402_MBTAPBNS\endcsname{\reviewed{\ensuremath{<0.01}}}
\expandafter\def\csname GW231118_090602_MBTAPBNS\endcsname{\reviewed{\ensuremath{<0.01}}}
\expandafter\def\csname GW231119_075248_MBTAPBNS\endcsname{\reviewed{\ensuremath{<0.01}}}
\expandafter\def\csname GW231120_022103_MBTAPBNS\endcsname{\reviewed{\ensuremath{<0.01}}}
\expandafter\def\csname GW231123_135430_MBTAPBNS\endcsname{\reviewed{\ensuremath{<0.01}}}
\expandafter\def\csname GW231126_010928_MBTAPBNS\endcsname{\reviewed{\ensuremath{<0.01}}}
\expandafter\def\csname GW231127_061546_MBTAPBNS\endcsname{\reviewed{\ensuremath{<0.01}}}
\expandafter\def\csname GW231127_165300_MBTAPBNS\endcsname{\reviewed{\ensuremath{<0.01}}}
\expandafter\def\csname GW231129_081745_MBTAPBNS\endcsname{\reviewed{\ensuremath{<0.01}}}
\expandafter\def\csname GW231204_090648_MBTAPBNS\endcsname{\reviewed{\text{--}}}
\expandafter\def\csname GW231206_010629_MBTAPBNS\endcsname{\reviewed{\ensuremath{<0.01}}}
\expandafter\def\csname GW231206_233134_MBTAPBNS\endcsname{\reviewed{\ensuremath{<0.01}}}
\expandafter\def\csname GW231206_233901_MBTAPBNS\endcsname{\reviewed{\ensuremath{<0.01}}}
\expandafter\def\csname GW231213_111417_MBTAPBNS\endcsname{\reviewed{\ensuremath{<0.01}}}
\expandafter\def\csname GW231220_173406_MBTAPBNS\endcsname{\reviewed{\text{--}}}
\expandafter\def\csname GW231221_135041_MBTAPBNS\endcsname{\reviewed{\ensuremath{<0.01}}}
\expandafter\def\csname GW231223_032836_MBTAPBNS\endcsname{\reviewed{\ensuremath{<0.01}}}
\expandafter\def\csname GW231223_075055_MBTAPBNS\endcsname{\reviewed{\ensuremath{<0.01}}}
\expandafter\def\csname GW231223_202619_MBTAPBNS\endcsname{\reviewed{\text{--}}}
\expandafter\def\csname GW231224_024321_MBTAPBNS\endcsname{\reviewed{\ensuremath{<0.01}}}
\expandafter\def\csname GW231226_101520_MBTAPBNS\endcsname{\reviewed{\ensuremath{<0.01}}}
\expandafter\def\csname GW231230_170116_MBTAPBNS\endcsname{\reviewed{\text{--}}}
\expandafter\def\csname GW231231_120147_MBTAPBNS\endcsname{\reviewed{\ensuremath{<0.01}}}
\expandafter\def\csname GW231231_154016_MBTAPBNS\endcsname{\reviewed{\text{--}}}
\expandafter\def\csname GW240104_164932_MBTAPBNS\endcsname{\reviewed{\text{--}}}
\expandafter\def\csname GW240105_151143_MBTAPBNS\endcsname{\reviewed{\text{--}}}
\expandafter\def\csname GW240107_013215_MBTAPBNS\endcsname{\reviewed{\ensuremath{<0.01}}}
\expandafter\def\csname GW240109_050431_MBTAPBNS\endcsname{\reviewed{\text{--}}}

\expandafter\def\csname GW230517_044807_MBTAPNSBH\endcsname{\reviewed{\text{--}}}
\expandafter\def\csname GW230518_125908_MBTAPNSBH\endcsname{\reviewed{0.75}}
\expandafter\def\csname GW230528_145129_MBTAPNSBH\endcsname{\reviewed{\text{--}}}
\expandafter\def\csname GW230529_181500_MBTAPNSBH\endcsname{\reviewed{0.21}}
\expandafter\def\csname GW230531_141100_MBTAPNSBH\endcsname{\reviewed{\text{--}}}
\expandafter\def\csname GW230601_224134_MBTAPNSBH\endcsname{\reviewed{\ensuremath{<0.01}}}
\expandafter\def\csname GW230603_174756_MBTAPNSBH\endcsname{\reviewed{\ensuremath{<0.01}}}
\expandafter\def\csname GW230605_065343_MBTAPNSBH\endcsname{\reviewed{\ensuremath{<0.01}}}
\expandafter\def\csname GW230606_004305_MBTAPNSBH\endcsname{\reviewed{\ensuremath{<0.01}}}
\expandafter\def\csname GW230606_024545_MBTAPNSBH\endcsname{\reviewed{\text{--}}}
\expandafter\def\csname GW230606_065320_MBTAPNSBH\endcsname{\reviewed{\text{--}}}
\expandafter\def\csname GW230608_205047_MBTAPNSBH\endcsname{\reviewed{\ensuremath{<0.01}}}
\expandafter\def\csname GW230609_010824_MBTAPNSBH\endcsname{\reviewed{\ensuremath{<0.01}}}
\expandafter\def\csname GW230609_064958_MBTAPNSBH\endcsname{\reviewed{\ensuremath{<0.01}}}
\expandafter\def\csname GW230610_061439_MBTAPNSBH\endcsname{\reviewed{\text{--}}}
\expandafter\def\csname GW230615_160825_MBTAPNSBH\endcsname{\reviewed{\text{--}}}
\expandafter\def\csname GW230618_102550_MBTAPNSBH\endcsname{\reviewed{\text{--}}}
\expandafter\def\csname GW230624_113103_MBTAPNSBH\endcsname{\reviewed{\ensuremath{<0.01}}}
\expandafter\def\csname GW230624_214944_MBTAPNSBH\endcsname{\reviewed{\text{--}}}
\expandafter\def\csname GW230625_211655_MBTAPNSBH\endcsname{\reviewed{\ensuremath{<0.01}}}
\expandafter\def\csname GW230627_015337_MBTAPNSBH\endcsname{\reviewed{0.01}}
\expandafter\def\csname GW230628_231200_MBTAPNSBH\endcsname{\reviewed{\ensuremath{<0.01}}}
\expandafter\def\csname GW230630_070659_MBTAPNSBH\endcsname{\reviewed{\text{--}}}
\expandafter\def\csname GW230630_125806_MBTAPNSBH\endcsname{\reviewed{\ensuremath{<0.01}}}
\expandafter\def\csname GW230630_234532_MBTAPNSBH\endcsname{\reviewed{\ensuremath{<0.01}}}
\expandafter\def\csname GW230702_162025_MBTAPNSBH\endcsname{\reviewed{\ensuremath{<0.01}}}
\expandafter\def\csname GW230702_185453_MBTAPNSBH\endcsname{\reviewed{\ensuremath{<0.01}}}
\expandafter\def\csname GW230704_021211_MBTAPNSBH\endcsname{\reviewed{\ensuremath{<0.01}}}
\expandafter\def\csname GW230704_212616_MBTAPNSBH\endcsname{\reviewed{\ensuremath{<0.01}}}
\expandafter\def\csname GW230706_104333_MBTAPNSBH\endcsname{\reviewed{\text{--}}}
\expandafter\def\csname GW230707_124047_MBTAPNSBH\endcsname{\reviewed{\ensuremath{<0.01}}}
\expandafter\def\csname GW230708_053705_MBTAPNSBH\endcsname{\reviewed{\ensuremath{<0.01}}}
\expandafter\def\csname GW230708_071859_MBTAPNSBH\endcsname{\reviewed{\ensuremath{<0.01}}}
\expandafter\def\csname GW230708_230935_MBTAPNSBH\endcsname{\reviewed{\ensuremath{<0.01}}}
\expandafter\def\csname GW230709_063445_MBTAPNSBH\endcsname{\reviewed{\ensuremath{<0.01}}}
\expandafter\def\csname GW230709_122727_MBTAPNSBH\endcsname{\reviewed{\ensuremath{<0.01}}}
\expandafter\def\csname GW230712_090405_MBTAPNSBH\endcsname{\reviewed{\text{--}}}
\expandafter\def\csname GW230717_102139_MBTAPNSBH\endcsname{\reviewed{\ensuremath{<0.01}}}
\expandafter\def\csname GW230721_222634_MBTAPNSBH\endcsname{\reviewed{\ensuremath{<0.01}}}
\expandafter\def\csname GW230723_084820_MBTAPNSBH\endcsname{\reviewed{\text{--}}}
\expandafter\def\csname GW230723_101834_MBTAPNSBH\endcsname{\reviewed{\ensuremath{<0.01}}}
\expandafter\def\csname GW230726_002940_MBTAPNSBH\endcsname{\reviewed{\text{--}}}
\expandafter\def\csname GW230728_083628_MBTAPNSBH\endcsname{\reviewed{\text{--}}}
\expandafter\def\csname GW230729_082317_MBTAPNSBH\endcsname{\reviewed{\text{--}}}
\expandafter\def\csname GW230731_215307_MBTAPNSBH\endcsname{\reviewed{\ensuremath{<0.01}}}
\expandafter\def\csname GW230803_033412_MBTAPNSBH\endcsname{\reviewed{\ensuremath{<0.01}}}
\expandafter\def\csname GW230805_034249_MBTAPNSBH\endcsname{\reviewed{\ensuremath{<0.01}}}
\expandafter\def\csname GW230806_204041_MBTAPNSBH\endcsname{\reviewed{\ensuremath{<0.01}}}
\expandafter\def\csname GW230807_205045_MBTAPNSBH\endcsname{\reviewed{\text{--}}}
\expandafter\def\csname GW230811_032116_MBTAPNSBH\endcsname{\reviewed{\ensuremath{<0.01}}}
\expandafter\def\csname GW230814_061920_MBTAPNSBH\endcsname{\reviewed{\ensuremath{<0.01}}}
\expandafter\def\csname GW230814_230901_MBTAPNSBH\endcsname{\reviewed{\text{--}}}
\expandafter\def\csname GW230817_212349_MBTAPNSBH\endcsname{\reviewed{\ensuremath{<0.01}}}
\expandafter\def\csname GW230819_171910_MBTAPNSBH\endcsname{\reviewed{\text{--}}}
\expandafter\def\csname GW230820_212515_MBTAPNSBH\endcsname{\reviewed{\ensuremath{<0.01}}}
\expandafter\def\csname GW230822_230337_MBTAPNSBH\endcsname{\reviewed{\ensuremath{<0.01}}}
\expandafter\def\csname GW230823_142524_MBTAPNSBH\endcsname{\reviewed{\ensuremath{<0.01}}}
\expandafter\def\csname GW230824_033047_MBTAPNSBH\endcsname{\reviewed{\ensuremath{<0.01}}}
\expandafter\def\csname GW230824_135331_MBTAPNSBH\endcsname{\reviewed{\text{--}}}
\expandafter\def\csname GW230825_041334_MBTAPNSBH\endcsname{\reviewed{\ensuremath{<0.01}}}
\expandafter\def\csname GW230830_064744_MBTAPNSBH\endcsname{\reviewed{\text{--}}}
\expandafter\def\csname GW230831_015414_MBTAPNSBH\endcsname{\reviewed{\ensuremath{<0.01}}}
\expandafter\def\csname GW230831_134621_MBTAPNSBH\endcsname{\reviewed{\ensuremath{<0.01}}}
\expandafter\def\csname GW230902_122814_MBTAPNSBH\endcsname{\reviewed{\ensuremath{<0.01}}}
\expandafter\def\csname GW230902_150325_MBTAPNSBH\endcsname{\reviewed{\text{--}}}
\expandafter\def\csname GW230902_172430_MBTAPNSBH\endcsname{\reviewed{\ensuremath{<0.01}}}
\expandafter\def\csname GW230902_224555_MBTAPNSBH\endcsname{\reviewed{\text{--}}}
\expandafter\def\csname GW230904_051013_MBTAPNSBH\endcsname{\reviewed{\ensuremath{<0.01}}}
\expandafter\def\csname GW230904_152545_MBTAPNSBH\endcsname{\reviewed{0.15}}
\expandafter\def\csname GW230911_195324_MBTAPNSBH\endcsname{\reviewed{\text{--}}}
\expandafter\def\csname GW230914_111401_MBTAPNSBH\endcsname{\reviewed{\ensuremath{<0.01}}}
\expandafter\def\csname GW230919_215712_MBTAPNSBH\endcsname{\reviewed{\ensuremath{<0.01}}}
\expandafter\def\csname GW230920_064709_MBTAPNSBH\endcsname{\reviewed{\ensuremath{<0.01}}}
\expandafter\def\csname GW230920_071124_MBTAPNSBH\endcsname{\reviewed{\ensuremath{<0.01}}}
\expandafter\def\csname GW230922_020344_MBTAPNSBH\endcsname{\reviewed{\ensuremath{<0.01}}}
\expandafter\def\csname GW230922_040658_MBTAPNSBH\endcsname{\reviewed{\ensuremath{<0.01}}}
\expandafter\def\csname GW230924_124453_MBTAPNSBH\endcsname{\reviewed{\ensuremath{<0.01}}}
\expandafter\def\csname GW230925_143957_MBTAPNSBH\endcsname{\reviewed{\ensuremath{<0.01}}}
\expandafter\def\csname GW230927_043729_MBTAPNSBH\endcsname{\reviewed{\ensuremath{<0.01}}}
\expandafter\def\csname GW230927_153832_MBTAPNSBH\endcsname{\reviewed{\ensuremath{<0.01}}}
\expandafter\def\csname GW230928_215827_MBTAPNSBH\endcsname{\reviewed{\ensuremath{<0.01}}}
\expandafter\def\csname GW230930_110730_MBTAPNSBH\endcsname{\reviewed{\ensuremath{<0.01}}}
\expandafter\def\csname GW231001_140220_MBTAPNSBH\endcsname{\reviewed{\ensuremath{<0.01}}}
\expandafter\def\csname GW231002_143916_MBTAPNSBH\endcsname{\reviewed{\ensuremath{<0.01}}}
\expandafter\def\csname GW231004_232346_MBTAPNSBH\endcsname{\reviewed{\text{--}}}
\expandafter\def\csname GW231005_021030_MBTAPNSBH\endcsname{\reviewed{\ensuremath{<0.01}}}
\expandafter\def\csname GW231005_091549_MBTAPNSBH\endcsname{\reviewed{\ensuremath{<0.01}}}
\expandafter\def\csname GW231005_144455_MBTAPNSBH\endcsname{\reviewed{\text{--}}}
\expandafter\def\csname GW231007_134720_MBTAPNSBH\endcsname{\reviewed{\text{--}}}
\expandafter\def\csname GW231008_142521_MBTAPNSBH\endcsname{\reviewed{\ensuremath{<0.01}}}
\expandafter\def\csname GW231013_135504_MBTAPNSBH\endcsname{\reviewed{\text{--}}}
\expandafter\def\csname GW231014_040532_MBTAPNSBH\endcsname{\reviewed{\ensuremath{<0.01}}}
\expandafter\def\csname GW231018_233037_MBTAPNSBH\endcsname{\reviewed{\ensuremath{<0.01}}}
\expandafter\def\csname GW231020_142947_MBTAPNSBH\endcsname{\reviewed{\ensuremath{<0.01}}}
\expandafter\def\csname GW231024_023603_MBTAPNSBH\endcsname{\reviewed{\text{--}}}
\expandafter\def\csname GW231025_142306_MBTAPNSBH\endcsname{\reviewed{\text{--}}}
\expandafter\def\csname GW231026_130704_MBTAPNSBH\endcsname{\reviewed{\ensuremath{<0.01}}}
\expandafter\def\csname GW231028_153006_MBTAPNSBH\endcsname{\reviewed{\ensuremath{<0.01}}}
\expandafter\def\csname GW231029_111508_MBTAPNSBH\endcsname{\reviewed{\text{--}}}
\expandafter\def\csname GW231102_052214_MBTAPNSBH\endcsname{\reviewed{\ensuremath{<0.01}}}
\expandafter\def\csname GW231102_071736_MBTAPNSBH\endcsname{\reviewed{\ensuremath{<0.01}}}
\expandafter\def\csname GW231102_232433_MBTAPNSBH\endcsname{\reviewed{\ensuremath{<0.01}}}
\expandafter\def\csname GW231104_133418_MBTAPNSBH\endcsname{\reviewed{\ensuremath{<0.01}}}
\expandafter\def\csname GW231108_125142_MBTAPNSBH\endcsname{\reviewed{\ensuremath{<0.01}}}
\expandafter\def\csname GW231110_040320_MBTAPNSBH\endcsname{\reviewed{\ensuremath{<0.01}}}
\expandafter\def\csname GW231113_062050_MBTAPNSBH\endcsname{\reviewed{\ensuremath{<0.01}}}
\expandafter\def\csname GW231113_112825_MBTAPNSBH\endcsname{\reviewed{\text{--}}}
\expandafter\def\csname GW231113_122623_MBTAPNSBH\endcsname{\reviewed{\ensuremath{<0.01}}}
\expandafter\def\csname GW231113_150041_MBTAPNSBH\endcsname{\reviewed{\ensuremath{<0.01}}}
\expandafter\def\csname GW231113_200417_MBTAPNSBH\endcsname{\reviewed{\ensuremath{<0.01}}}
\expandafter\def\csname GW231114_043211_MBTAPNSBH\endcsname{\reviewed{\ensuremath{<0.01}}}
\expandafter\def\csname GW231118_005626_MBTAPNSBH\endcsname{\reviewed{\ensuremath{<0.01}}}
\expandafter\def\csname GW231118_071402_MBTAPNSBH\endcsname{\reviewed{\ensuremath{<0.01}}}
\expandafter\def\csname GW231118_090602_MBTAPNSBH\endcsname{\reviewed{\ensuremath{<0.01}}}
\expandafter\def\csname GW231119_075248_MBTAPNSBH\endcsname{\reviewed{\ensuremath{<0.01}}}
\expandafter\def\csname GW231120_022103_MBTAPNSBH\endcsname{\reviewed{\ensuremath{<0.01}}}
\expandafter\def\csname GW231123_135430_MBTAPNSBH\endcsname{\reviewed{\ensuremath{<0.01}}}
\expandafter\def\csname GW231126_010928_MBTAPNSBH\endcsname{\reviewed{\ensuremath{<0.01}}}
\expandafter\def\csname GW231127_061546_MBTAPNSBH\endcsname{\reviewed{\ensuremath{<0.01}}}
\expandafter\def\csname GW231127_165300_MBTAPNSBH\endcsname{\reviewed{\ensuremath{<0.01}}}
\expandafter\def\csname GW231129_081745_MBTAPNSBH\endcsname{\reviewed{\ensuremath{<0.01}}}
\expandafter\def\csname GW231204_090648_MBTAPNSBH\endcsname{\reviewed{\text{--}}}
\expandafter\def\csname GW231206_010629_MBTAPNSBH\endcsname{\reviewed{\ensuremath{<0.01}}}
\expandafter\def\csname GW231206_233134_MBTAPNSBH\endcsname{\reviewed{\ensuremath{<0.01}}}
\expandafter\def\csname GW231206_233901_MBTAPNSBH\endcsname{\reviewed{\ensuremath{<0.01}}}
\expandafter\def\csname GW231213_111417_MBTAPNSBH\endcsname{\reviewed{\ensuremath{<0.01}}}
\expandafter\def\csname GW231220_173406_MBTAPNSBH\endcsname{\reviewed{\text{--}}}
\expandafter\def\csname GW231221_135041_MBTAPNSBH\endcsname{\reviewed{\ensuremath{<0.01}}}
\expandafter\def\csname GW231223_032836_MBTAPNSBH\endcsname{\reviewed{\ensuremath{<0.01}}}
\expandafter\def\csname GW231223_075055_MBTAPNSBH\endcsname{\reviewed{\ensuremath{<0.01}}}
\expandafter\def\csname GW231223_202619_MBTAPNSBH\endcsname{\reviewed{\text{--}}}
\expandafter\def\csname GW231224_024321_MBTAPNSBH\endcsname{\reviewed{\ensuremath{<0.01}}}
\expandafter\def\csname GW231226_101520_MBTAPNSBH\endcsname{\reviewed{\ensuremath{<0.01}}}
\expandafter\def\csname GW231230_170116_MBTAPNSBH\endcsname{\reviewed{\text{--}}}
\expandafter\def\csname GW231231_120147_MBTAPNSBH\endcsname{\reviewed{\ensuremath{<0.01}}}
\expandafter\def\csname GW231231_154016_MBTAPNSBH\endcsname{\reviewed{\text{--}}}
\expandafter\def\csname GW240104_164932_MBTAPNSBH\endcsname{\reviewed{\text{--}}}
\expandafter\def\csname GW240105_151143_MBTAPNSBH\endcsname{\reviewed{\text{--}}}
\expandafter\def\csname GW240107_013215_MBTAPNSBH\endcsname{\reviewed{\ensuremath{<0.01}}}
\expandafter\def\csname GW240109_050431_MBTAPNSBH\endcsname{\reviewed{\text{--}}}

\expandafter\def\csname GW230517_044807_PYCBCPTERRES\endcsname{\reviewed{\text{--}}}
\expandafter\def\csname GW230518_125908_PYCBCPTERRES\endcsname{\reviewed{2.2761184267818263e-05}}
\expandafter\def\csname GW230528_145129_PYCBCPTERRES\endcsname{\reviewed{\text{--}}}
\expandafter\def\csname GW230529_181500_PYCBCPTERRES\endcsname{\reviewed{2.0706250508130144e-05}}
\expandafter\def\csname GW230531_141100_PYCBCPTERRES\endcsname{\reviewed{0.27705221860258}}
\expandafter\def\csname GW230601_224134_PYCBCPTERRES\endcsname{\reviewed{3.0420862751687186e-05}}
\expandafter\def\csname GW230603_174756_PYCBCPTERRES\endcsname{\reviewed{0.2109382374193579}}
\expandafter\def\csname GW230605_065343_PYCBCPTERRES\endcsname{\reviewed{5.36165923278514e-07}}
\expandafter\def\csname GW230606_004305_PYCBCPTERRES\endcsname{\reviewed{3.742723929712169e-07}}
\expandafter\def\csname GW230606_024545_PYCBCPTERRES\endcsname{\reviewed{0.12341755237443366}}
\expandafter\def\csname GW230606_065320_PYCBCPTERRES\endcsname{\reviewed{\text{--}}}
\expandafter\def\csname GW230608_205047_PYCBCPTERRES\endcsname{\reviewed{\text{--}}}
\expandafter\def\csname GW230609_010824_PYCBCPTERRES\endcsname{\reviewed{0.14957880277381008}}
\expandafter\def\csname GW230609_064958_PYCBCPTERRES\endcsname{\reviewed{3.9006116045688315e-06}}
\expandafter\def\csname GW230610_061439_PYCBCPTERRES\endcsname{\reviewed{\text{--}}}
\expandafter\def\csname GW230615_160825_PYCBCPTERRES\endcsname{\reviewed{\text{--}}}
\expandafter\def\csname GW230618_102550_PYCBCPTERRES\endcsname{\reviewed{0.403357726836439}}
\expandafter\def\csname GW230624_113103_PYCBCPTERRES\endcsname{\reviewed{4.094475853205408e-05}}
\expandafter\def\csname GW230624_214944_PYCBCPTERRES\endcsname{\reviewed{0.26256836209536655}}
\expandafter\def\csname GW230625_211655_PYCBCPTERRES\endcsname{\reviewed{0.3889532579436855}}
\expandafter\def\csname GW230627_015337_PYCBCPTERRES\endcsname{\reviewed{8.764642892128009e-07}}
\expandafter\def\csname GW230628_231200_PYCBCPTERRES\endcsname{\reviewed{9.285791174572654e-08}}
\expandafter\def\csname GW230630_070659_PYCBCPTERRES\endcsname{\reviewed{\text{--}}}
\expandafter\def\csname GW230630_125806_PYCBCPTERRES\endcsname{\reviewed{0.0025732112568797906}}
\expandafter\def\csname GW230630_234532_PYCBCPTERRES\endcsname{\reviewed{0.0011860938117123662}}
\expandafter\def\csname GW230702_162025_PYCBCPTERRES\endcsname{\reviewed{\text{--}}}
\expandafter\def\csname GW230702_185453_PYCBCPTERRES\endcsname{\reviewed{5.628180506395575e-05}}
\expandafter\def\csname GW230704_021211_PYCBCPTERRES\endcsname{\reviewed{0.0018561881456254743}}
\expandafter\def\csname GW230704_212616_PYCBCPTERRES\endcsname{\reviewed{\text{--}}}
\expandafter\def\csname GW230706_104333_PYCBCPTERRES\endcsname{\reviewed{0.01437577921534676}}
\expandafter\def\csname GW230707_124047_PYCBCPTERRES\endcsname{\reviewed{1.5008307516672438e-05}}
\expandafter\def\csname GW230708_053705_PYCBCPTERRES\endcsname{\reviewed{0.0014175253864351196}}
\expandafter\def\csname GW230708_071859_PYCBCPTERRES\endcsname{\reviewed{0.8969206922402188}}
\expandafter\def\csname GW230708_230935_PYCBCPTERRES\endcsname{\reviewed{2.8787973534604535e-05}}
\expandafter\def\csname GW230709_063445_PYCBCPTERRES\endcsname{\reviewed{0.19649318627817394}}
\expandafter\def\csname GW230709_122727_PYCBCPTERRES\endcsname{\reviewed{2.8787973534604535e-05}}
\expandafter\def\csname GW230712_090405_PYCBCPTERRES\endcsname{\reviewed{0.8251400908529057}}
\expandafter\def\csname GW230717_102139_PYCBCPTERRES\endcsname{\reviewed{0.3265068304396401}}
\expandafter\def\csname GW230721_222634_PYCBCPTERRES\endcsname{\reviewed{\text{--}}}
\expandafter\def\csname GW230723_084820_PYCBCPTERRES\endcsname{\reviewed{\text{--}}}
\expandafter\def\csname GW230723_101834_PYCBCPTERRES\endcsname{\reviewed{3.752888298597822e-06}}
\expandafter\def\csname GW230726_002940_PYCBCPTERRES\endcsname{\reviewed{0.3219849149065419}}
\expandafter\def\csname GW230728_083628_PYCBCPTERRES\endcsname{\reviewed{\text{--}}}
\expandafter\def\csname GW230729_082317_PYCBCPTERRES\endcsname{\reviewed{0.2218673622187965}}
\expandafter\def\csname GW230731_215307_PYCBCPTERRES\endcsname{\reviewed{3.279996615601966e-07}}
\expandafter\def\csname GW230803_033412_PYCBCPTERRES\endcsname{\reviewed{0.0027088455033198373}}
\expandafter\def\csname GW230805_034249_PYCBCPTERRES\endcsname{\reviewed{2.336486976332282e-05}}
\expandafter\def\csname GW230806_204041_PYCBCPTERRES\endcsname{\reviewed{0.00024171904512254708}}
\expandafter\def\csname GW230807_205045_PYCBCPTERRES\endcsname{\reviewed{\text{--}}}
\expandafter\def\csname GW230811_032116_PYCBCPTERRES\endcsname{\reviewed{4.73556002713085e-07}}
\expandafter\def\csname GW230814_061920_PYCBCPTERRES\endcsname{\reviewed{1.7927146429657014e-05}}
\expandafter\def\csname GW230814_230901_PYCBCPTERRES\endcsname{\reviewed{7.81308106658964e-07}}
\expandafter\def\csname GW230817_212349_PYCBCPTERRES\endcsname{\reviewed{0.14077525854303152}}
\expandafter\def\csname GW230819_171910_PYCBCPTERRES\endcsname{\reviewed{0.18472623754027653}}
\expandafter\def\csname GW230820_212515_PYCBCPTERRES\endcsname{\reviewed{0.025852064450804978}}
\expandafter\def\csname GW230822_230337_PYCBCPTERRES\endcsname{\reviewed{0.14077525854303152}}
\expandafter\def\csname GW230823_142524_PYCBCPTERRES\endcsname{\reviewed{0.8973763467126616}}
\expandafter\def\csname GW230824_033047_PYCBCPTERRES\endcsname{\reviewed{1.7567721682164526e-07}}
\expandafter\def\csname GW230824_135331_PYCBCPTERRES\endcsname{\reviewed{\text{--}}}
\expandafter\def\csname GW230825_041334_PYCBCPTERRES\endcsname{\reviewed{0.01770873050632544}}
\expandafter\def\csname GW230830_064744_PYCBCPTERRES\endcsname{\reviewed{\text{--}}}
\expandafter\def\csname GW230831_015414_PYCBCPTERRES\endcsname{\reviewed{0.002673648869601823}}
\expandafter\def\csname GW230831_134621_PYCBCPTERRES\endcsname{\reviewed{0.20028976241101074}}
\expandafter\def\csname GW230902_122814_PYCBCPTERRES\endcsname{\reviewed{\text{--}}}
\expandafter\def\csname GW230902_150325_PYCBCPTERRES\endcsname{\reviewed{\text{--}}}
\expandafter\def\csname GW230902_172430_PYCBCPTERRES\endcsname{\reviewed{0.4003357985153259}}
\expandafter\def\csname GW230902_224555_PYCBCPTERRES\endcsname{\reviewed{0.4857281337736814}}
\expandafter\def\csname GW230904_051013_PYCBCPTERRES\endcsname{\reviewed{8.102808288288377e-06}}
\expandafter\def\csname GW230904_152545_PYCBCPTERRES\endcsname{\reviewed{0.25368246023401064}}
\expandafter\def\csname GW230911_195324_PYCBCPTERRES\endcsname{\reviewed{9.413812940679332e-05}}
\expandafter\def\csname GW230914_111401_PYCBCPTERRES\endcsname{\reviewed{6.00285468673145e-08}}
\expandafter\def\csname GW230919_215712_PYCBCPTERRES\endcsname{\reviewed{2.3069790503196302e-07}}
\expandafter\def\csname GW230920_064709_PYCBCPTERRES\endcsname{\reviewed{0.21099721563798862}}
\expandafter\def\csname GW230920_071124_PYCBCPTERRES\endcsname{\reviewed{5.036451151863508e-06}}
\expandafter\def\csname GW230922_020344_PYCBCPTERRES\endcsname{\reviewed{1.2121915570788016e-05}}
\expandafter\def\csname GW230922_040658_PYCBCPTERRES\endcsname{\reviewed{2.456116793683899e-05}}
\expandafter\def\csname GW230924_124453_PYCBCPTERRES\endcsname{\reviewed{7.099928050759841e-08}}
\expandafter\def\csname GW230925_143957_PYCBCPTERRES\endcsname{\reviewed{\text{--}}}
\expandafter\def\csname GW230927_043729_PYCBCPTERRES\endcsname{\reviewed{1.51616305402974e-08}}
\expandafter\def\csname GW230927_153832_PYCBCPTERRES\endcsname{\reviewed{4.103326549971245e-07}}
\expandafter\def\csname GW230928_215827_PYCBCPTERRES\endcsname{\reviewed{2.146988744856002e-05}}
\expandafter\def\csname GW230930_110730_PYCBCPTERRES\endcsname{\reviewed{0.006596510060684056}}
\expandafter\def\csname GW231001_140220_PYCBCPTERRES\endcsname{\reviewed{2.602959974426328e-06}}
\expandafter\def\csname GW231002_143916_PYCBCPTERRES\endcsname{\reviewed{0.9573022099646458}}
\expandafter\def\csname GW231004_232346_PYCBCPTERRES\endcsname{\reviewed{\text{--}}}
\expandafter\def\csname GW231005_021030_PYCBCPTERRES\endcsname{\reviewed{0.0014484679306953035}}
\expandafter\def\csname GW231005_091549_PYCBCPTERRES\endcsname{\reviewed{0.03946732157393203}}
\expandafter\def\csname GW231005_144455_PYCBCPTERRES\endcsname{\reviewed{0.48456303926336863}}
\expandafter\def\csname GW231007_134720_PYCBCPTERRES\endcsname{\reviewed{\text{--}}}
\expandafter\def\csname GW231008_142521_PYCBCPTERRES\endcsname{\reviewed{0.0009129736879984388}}
\expandafter\def\csname GW231013_135504_PYCBCPTERRES\endcsname{\reviewed{0.4696603791563023}}
\expandafter\def\csname GW231014_040532_PYCBCPTERRES\endcsname{\reviewed{0.037801499064584715}}
\expandafter\def\csname GW231018_233037_PYCBCPTERRES\endcsname{\reviewed{0.7097803854205705}}
\expandafter\def\csname GW231020_142947_PYCBCPTERRES\endcsname{\reviewed{2.583834398376719e-07}}
\expandafter\def\csname GW231024_023603_PYCBCPTERRES\endcsname{\reviewed{\text{--}}}
\expandafter\def\csname GW231025_142306_PYCBCPTERRES\endcsname{\reviewed{\text{--}}}
\expandafter\def\csname GW231026_130704_PYCBCPTERRES\endcsname{\reviewed{0.05257455789519792}}
\expandafter\def\csname GW231028_153006_PYCBCPTERRES\endcsname{\reviewed{5.292056750043301e-07}}
\expandafter\def\csname GW231029_111508_PYCBCPTERRES\endcsname{\reviewed{\text{--}}}
\expandafter\def\csname GW231102_052214_PYCBCPTERRES\endcsname{\reviewed{\text{--}}}
\expandafter\def\csname GW231102_071736_PYCBCPTERRES\endcsname{\reviewed{3.1695414767291855e-07}}
\expandafter\def\csname GW231102_232433_PYCBCPTERRES\endcsname{\reviewed{\text{--}}}
\expandafter\def\csname GW231104_133418_PYCBCPTERRES\endcsname{\reviewed{4.956782029259403e-07}}
\expandafter\def\csname GW231108_125142_PYCBCPTERRES\endcsname{\reviewed{2.8026156955095245e-07}}
\expandafter\def\csname GW231110_040320_PYCBCPTERRES\endcsname{\reviewed{1.6971396941113005e-07}}
\expandafter\def\csname GW231113_062050_PYCBCPTERRES\endcsname{\reviewed{0.9260188834188405}}
\expandafter\def\csname GW231113_112825_PYCBCPTERRES\endcsname{\reviewed{\text{--}}}
\expandafter\def\csname GW231113_122623_PYCBCPTERRES\endcsname{\reviewed{0.004772007105740451}}
\expandafter\def\csname GW231113_150041_PYCBCPTERRES\endcsname{\reviewed{0.03398555008517555}}
\expandafter\def\csname GW231113_200417_PYCBCPTERRES\endcsname{\reviewed{8.212755463715297e-08}}
\expandafter\def\csname GW231114_043211_PYCBCPTERRES\endcsname{\reviewed{0.00010233428552256426}}
\expandafter\def\csname GW231118_005626_PYCBCPTERRES\endcsname{\reviewed{8.850977607914467e-08}}
\expandafter\def\csname GW231118_071402_PYCBCPTERRES\endcsname{\reviewed{1.146715513278342e-05}}
\expandafter\def\csname GW231118_090602_PYCBCPTERRES\endcsname{\reviewed{9.532580743750707e-08}}
\expandafter\def\csname GW231119_075248_PYCBCPTERRES\endcsname{\reviewed{0.00019264505142403405}}
\expandafter\def\csname GW231120_022103_PYCBCPTERRES\endcsname{\reviewed{0.10153400289719525}}
\expandafter\def\csname GW231123_135430_PYCBCPTERRES\endcsname{\reviewed{0.0002288121827238177}}
\expandafter\def\csname GW231126_010928_PYCBCPTERRES\endcsname{\reviewed{0.1380730748477545}}
\expandafter\def\csname GW231127_061546_PYCBCPTERRES\endcsname{\reviewed{0.8956937140601694}}
\expandafter\def\csname GW231127_165300_PYCBCPTERRES\endcsname{\reviewed{0.01904454263529115}}
\expandafter\def\csname GW231129_081745_PYCBCPTERRES\endcsname{\reviewed{0.026784475999309953}}
\expandafter\def\csname GW231204_090648_PYCBCPTERRES\endcsname{\reviewed{\text{--}}}
\expandafter\def\csname GW231206_010629_PYCBCPTERRES\endcsname{\reviewed{0.6946814071969569}}
\expandafter\def\csname GW231206_233134_PYCBCPTERRES\endcsname{\reviewed{1.313082931654379e-07}}
\expandafter\def\csname GW231206_233901_PYCBCPTERRES\endcsname{\reviewed{6.249999897051574e-07}}
\expandafter\def\csname GW231213_111417_PYCBCPTERRES\endcsname{\reviewed{8.42424236111206e-08}}
\expandafter\def\csname GW231220_173406_PYCBCPTERRES\endcsname{\reviewed{0.17040792787586376}}
\expandafter\def\csname GW231221_135041_PYCBCPTERRES\endcsname{\reviewed{0.8900122486565316}}
\expandafter\def\csname GW231223_032836_PYCBCPTERRES\endcsname{\reviewed{2.9651317758048384e-05}}
\expandafter\def\csname GW231223_075055_PYCBCPTERRES\endcsname{\reviewed{0.018578179587042006}}
\expandafter\def\csname GW231223_202619_PYCBCPTERRES\endcsname{\reviewed{0.0004525432022740235}}
\expandafter\def\csname GW231224_024321_PYCBCPTERRES\endcsname{\reviewed{3.024371182630258e-08}}
\expandafter\def\csname GW231226_101520_PYCBCPTERRES\endcsname{\reviewed{4.3284262432507986e-07}}
\expandafter\def\csname GW231230_170116_PYCBCPTERRES\endcsname{\reviewed{\text{--}}}
\expandafter\def\csname GW231231_120147_PYCBCPTERRES\endcsname{\reviewed{0.1414946994482477}}
\expandafter\def\csname GW231231_154016_PYCBCPTERRES\endcsname{\reviewed{1.0025624608878478e-08}}
\expandafter\def\csname GW240104_164932_PYCBCPTERRES\endcsname{\reviewed{0.008130568828313667}}
\expandafter\def\csname GW240105_151143_PYCBCPTERRES\endcsname{\reviewed{0.25534049904461353}}
\expandafter\def\csname GW240107_013215_PYCBCPTERRES\endcsname{\reviewed{0.0008005822406822746}}
\expandafter\def\csname GW240109_050431_PYCBCPTERRES\endcsname{\reviewed{7.173889182328445e-05}}

\expandafter\def\csname GW230517_044807_PYCBCPASTRO\endcsname{\reviewed{\text{--}}}
\expandafter\def\csname GW230518_125908_PYCBCPASTRO\endcsname{\reviewed{\ensuremath{>0.99}}}
\expandafter\def\csname GW230528_145129_PYCBCPASTRO\endcsname{\reviewed{\text{--}}}
\expandafter\def\csname GW230529_181500_PYCBCPASTRO\endcsname{\reviewed{\ensuremath{>0.99}}}
\expandafter\def\csname GW230531_141100_PYCBCPASTRO\endcsname{\reviewed{0.72}}
\expandafter\def\csname GW230601_224134_PYCBCPASTRO\endcsname{\reviewed{\ensuremath{>0.99}}}
\expandafter\def\csname GW230603_174756_PYCBCPASTRO\endcsname{\reviewed{0.79}}
\expandafter\def\csname GW230605_065343_PYCBCPASTRO\endcsname{\reviewed{\ensuremath{>0.99}}}
\expandafter\def\csname GW230606_004305_PYCBCPASTRO\endcsname{\reviewed{\ensuremath{>0.99}}}
\expandafter\def\csname GW230606_024545_PYCBCPASTRO\endcsname{\reviewed{0.88}}
\expandafter\def\csname GW230606_065320_PYCBCPASTRO\endcsname{\reviewed{\text{--}}}
\expandafter\def\csname GW230608_205047_PYCBCPASTRO\endcsname{\reviewed{\text{--}}}
\expandafter\def\csname GW230609_010824_PYCBCPASTRO\endcsname{\reviewed{0.85}}
\expandafter\def\csname GW230609_064958_PYCBCPASTRO\endcsname{\reviewed{\ensuremath{>0.99}}}
\expandafter\def\csname GW230610_061439_PYCBCPASTRO\endcsname{\reviewed{\text{--}}}
\expandafter\def\csname GW230615_160825_PYCBCPASTRO\endcsname{\reviewed{\text{--}}}
\expandafter\def\csname GW230618_102550_PYCBCPASTRO\endcsname{\reviewed{0.60}}
\expandafter\def\csname GW230624_113103_PYCBCPASTRO\endcsname{\reviewed{\ensuremath{>0.99}}}
\expandafter\def\csname GW230624_214944_PYCBCPASTRO\endcsname{\reviewed{0.74}}
\expandafter\def\csname GW230625_211655_PYCBCPASTRO\endcsname{\reviewed{0.61}}
\expandafter\def\csname GW230627_015337_PYCBCPASTRO\endcsname{\reviewed{\ensuremath{>0.99}}}
\expandafter\def\csname GW230628_231200_PYCBCPASTRO\endcsname{\reviewed{\ensuremath{>0.99}}}
\expandafter\def\csname GW230630_070659_PYCBCPASTRO\endcsname{\reviewed{\text{--}}}
\expandafter\def\csname GW230630_125806_PYCBCPASTRO\endcsname{\reviewed{\ensuremath{>0.99}}}
\expandafter\def\csname GW230630_234532_PYCBCPASTRO\endcsname{\reviewed{\ensuremath{>0.99}}}
\expandafter\def\csname GW230702_162025_PYCBCPASTRO\endcsname{\reviewed{\text{--}}}
\expandafter\def\csname GW230702_185453_PYCBCPASTRO\endcsname{\reviewed{\ensuremath{>0.99}}}
\expandafter\def\csname GW230704_021211_PYCBCPASTRO\endcsname{\reviewed{\ensuremath{>0.99}}}
\expandafter\def\csname GW230704_212616_PYCBCPASTRO\endcsname{\reviewed{\text{--}}}
\expandafter\def\csname GW230706_104333_PYCBCPASTRO\endcsname{\reviewed{0.99}}
\expandafter\def\csname GW230707_124047_PYCBCPASTRO\endcsname{\reviewed{\ensuremath{>0.99}}}
\expandafter\def\csname GW230708_053705_PYCBCPASTRO\endcsname{\reviewed{\ensuremath{>0.99}}}
\expandafter\def\csname GW230708_071859_PYCBCPASTRO\endcsname{\reviewed{0.10}}
\expandafter\def\csname GW230708_230935_PYCBCPASTRO\endcsname{\reviewed{\ensuremath{>0.99}}}
\expandafter\def\csname GW230709_063445_PYCBCPASTRO\endcsname{\reviewed{0.80}}
\expandafter\def\csname GW230709_122727_PYCBCPASTRO\endcsname{\reviewed{\ensuremath{>0.99}}}
\expandafter\def\csname GW230712_090405_PYCBCPASTRO\endcsname{\reviewed{0.17}}
\expandafter\def\csname GW230717_102139_PYCBCPASTRO\endcsname{\reviewed{0.67}}
\expandafter\def\csname GW230721_222634_PYCBCPASTRO\endcsname{\reviewed{\text{--}}}
\expandafter\def\csname GW230723_084820_PYCBCPASTRO\endcsname{\reviewed{\text{--}}}
\expandafter\def\csname GW230723_101834_PYCBCPASTRO\endcsname{\reviewed{\ensuremath{>0.99}}}
\expandafter\def\csname GW230726_002940_PYCBCPASTRO\endcsname{\reviewed{0.68}}
\expandafter\def\csname GW230728_083628_PYCBCPASTRO\endcsname{\reviewed{\text{--}}}
\expandafter\def\csname GW230729_082317_PYCBCPASTRO\endcsname{\reviewed{0.78}}
\expandafter\def\csname GW230731_215307_PYCBCPASTRO\endcsname{\reviewed{\ensuremath{>0.99}}}
\expandafter\def\csname GW230803_033412_PYCBCPASTRO\endcsname{\reviewed{\ensuremath{>0.99}}}
\expandafter\def\csname GW230805_034249_PYCBCPASTRO\endcsname{\reviewed{\ensuremath{>0.99}}}
\expandafter\def\csname GW230806_204041_PYCBCPASTRO\endcsname{\reviewed{\ensuremath{>0.99}}}
\expandafter\def\csname GW230807_205045_PYCBCPASTRO\endcsname{\reviewed{\text{--}}}
\expandafter\def\csname GW230811_032116_PYCBCPASTRO\endcsname{\reviewed{\ensuremath{>0.99}}}
\expandafter\def\csname GW230814_061920_PYCBCPASTRO\endcsname{\reviewed{\ensuremath{>0.99}}}
\expandafter\def\csname GW230814_230901_PYCBCPASTRO\endcsname{\reviewed{\ensuremath{>0.99}}}
\expandafter\def\csname GW230817_212349_PYCBCPASTRO\endcsname{\reviewed{0.86}}
\expandafter\def\csname GW230819_171910_PYCBCPASTRO\endcsname{\reviewed{0.82}}
\expandafter\def\csname GW230820_212515_PYCBCPASTRO\endcsname{\reviewed{0.97}}
\expandafter\def\csname GW230822_230337_PYCBCPASTRO\endcsname{\reviewed{0.86}}
\expandafter\def\csname GW230823_142524_PYCBCPASTRO\endcsname{\reviewed{0.10}}
\expandafter\def\csname GW230824_033047_PYCBCPASTRO\endcsname{\reviewed{\ensuremath{>0.99}}}
\expandafter\def\csname GW230824_135331_PYCBCPASTRO\endcsname{\reviewed{\text{--}}}
\expandafter\def\csname GW230825_041334_PYCBCPASTRO\endcsname{\reviewed{0.98}}
\expandafter\def\csname GW230830_064744_PYCBCPASTRO\endcsname{\reviewed{\text{--}}}
\expandafter\def\csname GW230831_015414_PYCBCPASTRO\endcsname{\reviewed{\ensuremath{>0.99}}}
\expandafter\def\csname GW230831_134621_PYCBCPASTRO\endcsname{\reviewed{0.80}}
\expandafter\def\csname GW230902_122814_PYCBCPASTRO\endcsname{\reviewed{\text{--}}}
\expandafter\def\csname GW230902_150325_PYCBCPASTRO\endcsname{\reviewed{\text{--}}}
\expandafter\def\csname GW230902_172430_PYCBCPASTRO\endcsname{\reviewed{0.60}}
\expandafter\def\csname GW230902_224555_PYCBCPASTRO\endcsname{\reviewed{0.51}}
\expandafter\def\csname GW230904_051013_PYCBCPASTRO\endcsname{\reviewed{\ensuremath{>0.99}}}
\expandafter\def\csname GW230904_152545_PYCBCPASTRO\endcsname{\reviewed{0.75}}
\expandafter\def\csname GW230911_195324_PYCBCPASTRO\endcsname{\reviewed{\ensuremath{>0.99}}}
\expandafter\def\csname GW230914_111401_PYCBCPASTRO\endcsname{\reviewed{\ensuremath{>0.99}}}
\expandafter\def\csname GW230919_215712_PYCBCPASTRO\endcsname{\reviewed{\ensuremath{>0.99}}}
\expandafter\def\csname GW230920_064709_PYCBCPASTRO\endcsname{\reviewed{0.79}}
\expandafter\def\csname GW230920_071124_PYCBCPASTRO\endcsname{\reviewed{\ensuremath{>0.99}}}
\expandafter\def\csname GW230922_020344_PYCBCPASTRO\endcsname{\reviewed{\ensuremath{>0.99}}}
\expandafter\def\csname GW230922_040658_PYCBCPASTRO\endcsname{\reviewed{\ensuremath{>0.99}}}
\expandafter\def\csname GW230924_124453_PYCBCPASTRO\endcsname{\reviewed{\ensuremath{>0.99}}}
\expandafter\def\csname GW230925_143957_PYCBCPASTRO\endcsname{\reviewed{\text{--}}}
\expandafter\def\csname GW230927_043729_PYCBCPASTRO\endcsname{\reviewed{\ensuremath{>0.99}}}
\expandafter\def\csname GW230927_153832_PYCBCPASTRO\endcsname{\reviewed{\ensuremath{>0.99}}}
\expandafter\def\csname GW230928_215827_PYCBCPASTRO\endcsname{\reviewed{\ensuremath{>0.99}}}
\expandafter\def\csname GW230930_110730_PYCBCPASTRO\endcsname{\reviewed{\ensuremath{>0.99}}}
\expandafter\def\csname GW231001_140220_PYCBCPASTRO\endcsname{\reviewed{\ensuremath{>0.99}}}
\expandafter\def\csname GW231002_143916_PYCBCPASTRO\endcsname{\reviewed{0.04}}
\expandafter\def\csname GW231004_232346_PYCBCPASTRO\endcsname{\reviewed{\text{--}}}
\expandafter\def\csname GW231005_021030_PYCBCPASTRO\endcsname{\reviewed{\ensuremath{>0.99}}}
\expandafter\def\csname GW231005_091549_PYCBCPASTRO\endcsname{\reviewed{0.96}}
\expandafter\def\csname GW231005_144455_PYCBCPASTRO\endcsname{\reviewed{0.52}}
\expandafter\def\csname GW231007_134720_PYCBCPASTRO\endcsname{\reviewed{\text{--}}}
\expandafter\def\csname GW231008_142521_PYCBCPASTRO\endcsname{\reviewed{\ensuremath{>0.99}}}
\expandafter\def\csname GW231013_135504_PYCBCPASTRO\endcsname{\reviewed{0.53}}
\expandafter\def\csname GW231014_040532_PYCBCPASTRO\endcsname{\reviewed{0.96}}
\expandafter\def\csname GW231018_233037_PYCBCPASTRO\endcsname{\reviewed{0.29}}
\expandafter\def\csname GW231020_142947_PYCBCPASTRO\endcsname{\reviewed{\ensuremath{>0.99}}}
\expandafter\def\csname GW231024_023603_PYCBCPASTRO\endcsname{\reviewed{\text{--}}}
\expandafter\def\csname GW231025_142306_PYCBCPASTRO\endcsname{\reviewed{\text{--}}}
\expandafter\def\csname GW231026_130704_PYCBCPASTRO\endcsname{\reviewed{0.95}}
\expandafter\def\csname GW231028_153006_PYCBCPASTRO\endcsname{\reviewed{\ensuremath{>0.99}}}
\expandafter\def\csname GW231029_111508_PYCBCPASTRO\endcsname{\reviewed{\text{--}}}
\expandafter\def\csname GW231102_052214_PYCBCPASTRO\endcsname{\reviewed{\text{--}}}
\expandafter\def\csname GW231102_071736_PYCBCPASTRO\endcsname{\reviewed{\ensuremath{>0.99}}}
\expandafter\def\csname GW231102_232433_PYCBCPASTRO\endcsname{\reviewed{\text{--}}}
\expandafter\def\csname GW231104_133418_PYCBCPASTRO\endcsname{\reviewed{\ensuremath{>0.99}}}
\expandafter\def\csname GW231108_125142_PYCBCPASTRO\endcsname{\reviewed{\ensuremath{>0.99}}}
\expandafter\def\csname GW231110_040320_PYCBCPASTRO\endcsname{\reviewed{\ensuremath{>0.99}}}
\expandafter\def\csname GW231113_062050_PYCBCPASTRO\endcsname{\reviewed{0.07}}
\expandafter\def\csname GW231113_112825_PYCBCPASTRO\endcsname{\reviewed{\text{--}}}
\expandafter\def\csname GW231113_122623_PYCBCPASTRO\endcsname{\reviewed{\ensuremath{>0.99}}}
\expandafter\def\csname GW231113_150041_PYCBCPASTRO\endcsname{\reviewed{0.97}}
\expandafter\def\csname GW231113_200417_PYCBCPASTRO\endcsname{\reviewed{\ensuremath{>0.99}}}
\expandafter\def\csname GW231114_043211_PYCBCPASTRO\endcsname{\reviewed{\ensuremath{>0.99}}}
\expandafter\def\csname GW231118_005626_PYCBCPASTRO\endcsname{\reviewed{\ensuremath{>0.99}}}
\expandafter\def\csname GW231118_071402_PYCBCPASTRO\endcsname{\reviewed{\ensuremath{>0.99}}}
\expandafter\def\csname GW231118_090602_PYCBCPASTRO\endcsname{\reviewed{\ensuremath{>0.99}}}
\expandafter\def\csname GW231119_075248_PYCBCPASTRO\endcsname{\reviewed{\ensuremath{>0.99}}}
\expandafter\def\csname GW231120_022103_PYCBCPASTRO\endcsname{\reviewed{0.90}}
\expandafter\def\csname GW231123_135430_PYCBCPASTRO\endcsname{\reviewed{\ensuremath{>0.99}}}
\expandafter\def\csname GW231126_010928_PYCBCPASTRO\endcsname{\reviewed{0.86}}
\expandafter\def\csname GW231127_061546_PYCBCPASTRO\endcsname{\reviewed{0.10}}
\expandafter\def\csname GW231127_165300_PYCBCPASTRO\endcsname{\reviewed{0.98}}
\expandafter\def\csname GW231129_081745_PYCBCPASTRO\endcsname{\reviewed{0.97}}
\expandafter\def\csname GW231204_090648_PYCBCPASTRO\endcsname{\reviewed{\text{--}}}
\expandafter\def\csname GW231206_010629_PYCBCPASTRO\endcsname{\reviewed{0.31}}
\expandafter\def\csname GW231206_233134_PYCBCPASTRO\endcsname{\reviewed{\ensuremath{>0.99}}}
\expandafter\def\csname GW231206_233901_PYCBCPASTRO\endcsname{\reviewed{\ensuremath{>0.99}}}
\expandafter\def\csname GW231213_111417_PYCBCPASTRO\endcsname{\reviewed{\ensuremath{>0.99}}}
\expandafter\def\csname GW231220_173406_PYCBCPASTRO\endcsname{\reviewed{0.83}}
\expandafter\def\csname GW231221_135041_PYCBCPASTRO\endcsname{\reviewed{0.11}}
\expandafter\def\csname GW231223_032836_PYCBCPASTRO\endcsname{\reviewed{\ensuremath{>0.99}}}
\expandafter\def\csname GW231223_075055_PYCBCPASTRO\endcsname{\reviewed{0.98}}
\expandafter\def\csname GW231223_202619_PYCBCPASTRO\endcsname{\reviewed{\ensuremath{>0.99}}}
\expandafter\def\csname GW231224_024321_PYCBCPASTRO\endcsname{\reviewed{\ensuremath{>0.99}}}
\expandafter\def\csname GW231226_101520_PYCBCPASTRO\endcsname{\reviewed{\ensuremath{>0.99}}}
\expandafter\def\csname GW231230_170116_PYCBCPASTRO\endcsname{\reviewed{\text{--}}}
\expandafter\def\csname GW231231_120147_PYCBCPASTRO\endcsname{\reviewed{0.86}}
\expandafter\def\csname GW231231_154016_PYCBCPASTRO\endcsname{\reviewed{\ensuremath{>0.99}}}
\expandafter\def\csname GW240104_164932_PYCBCPASTRO\endcsname{\reviewed{\ensuremath{>0.99}}}
\expandafter\def\csname GW240105_151143_PYCBCPASTRO\endcsname{\reviewed{0.74}}
\expandafter\def\csname GW240107_013215_PYCBCPASTRO\endcsname{\reviewed{\ensuremath{>0.99}}}
\expandafter\def\csname GW240109_050431_PYCBCPASTRO\endcsname{\reviewed{\ensuremath{>0.99}}}

\expandafter\def\csname GW230517_044807_PYCBCMEETSPASTROTHRESH\endcsname{\reviewed{}}
\expandafter\def\csname GW230518_125908_PYCBCMEETSPASTROTHRESH\endcsname{\reviewed{}}
\expandafter\def\csname GW230528_145129_PYCBCMEETSPASTROTHRESH\endcsname{\reviewed{}}
\expandafter\def\csname GW230529_181500_PYCBCMEETSPASTROTHRESH\endcsname{\reviewed{}}
\expandafter\def\csname GW230531_141100_PYCBCMEETSPASTROTHRESH\endcsname{\reviewed{}}
\expandafter\def\csname GW230601_224134_PYCBCMEETSPASTROTHRESH\endcsname{\reviewed{}}
\expandafter\def\csname GW230603_174756_PYCBCMEETSPASTROTHRESH\endcsname{\reviewed{}}
\expandafter\def\csname GW230605_065343_PYCBCMEETSPASTROTHRESH\endcsname{\reviewed{}}
\expandafter\def\csname GW230606_004305_PYCBCMEETSPASTROTHRESH\endcsname{\reviewed{}}
\expandafter\def\csname GW230606_024545_PYCBCMEETSPASTROTHRESH\endcsname{\reviewed{}}
\expandafter\def\csname GW230606_065320_PYCBCMEETSPASTROTHRESH\endcsname{\reviewed{}}
\expandafter\def\csname GW230608_205047_PYCBCMEETSPASTROTHRESH\endcsname{\reviewed{}}
\expandafter\def\csname GW230609_010824_PYCBCMEETSPASTROTHRESH\endcsname{\reviewed{}}
\expandafter\def\csname GW230609_064958_PYCBCMEETSPASTROTHRESH\endcsname{\reviewed{}}
\expandafter\def\csname GW230610_061439_PYCBCMEETSPASTROTHRESH\endcsname{\reviewed{}}
\expandafter\def\csname GW230615_160825_PYCBCMEETSPASTROTHRESH\endcsname{\reviewed{}}
\expandafter\def\csname GW230618_102550_PYCBCMEETSPASTROTHRESH\endcsname{\reviewed{}}
\expandafter\def\csname GW230624_113103_PYCBCMEETSPASTROTHRESH\endcsname{\reviewed{}}
\expandafter\def\csname GW230624_214944_PYCBCMEETSPASTROTHRESH\endcsname{\reviewed{}}
\expandafter\def\csname GW230625_211655_PYCBCMEETSPASTROTHRESH\endcsname{\reviewed{}}
\expandafter\def\csname GW230627_015337_PYCBCMEETSPASTROTHRESH\endcsname{\reviewed{}}
\expandafter\def\csname GW230628_231200_PYCBCMEETSPASTROTHRESH\endcsname{\reviewed{}}
\expandafter\def\csname GW230630_070659_PYCBCMEETSPASTROTHRESH\endcsname{\reviewed{}}
\expandafter\def\csname GW230630_125806_PYCBCMEETSPASTROTHRESH\endcsname{\reviewed{}}
\expandafter\def\csname GW230630_234532_PYCBCMEETSPASTROTHRESH\endcsname{\reviewed{}}
\expandafter\def\csname GW230702_162025_PYCBCMEETSPASTROTHRESH\endcsname{\reviewed{}}
\expandafter\def\csname GW230702_185453_PYCBCMEETSPASTROTHRESH\endcsname{\reviewed{}}
\expandafter\def\csname GW230704_021211_PYCBCMEETSPASTROTHRESH\endcsname{\reviewed{}}
\expandafter\def\csname GW230704_212616_PYCBCMEETSPASTROTHRESH\endcsname{\reviewed{}}
\expandafter\def\csname GW230706_104333_PYCBCMEETSPASTROTHRESH\endcsname{\reviewed{}}
\expandafter\def\csname GW230707_124047_PYCBCMEETSPASTROTHRESH\endcsname{\reviewed{}}
\expandafter\def\csname GW230708_053705_PYCBCMEETSPASTROTHRESH\endcsname{\reviewed{}}
\expandafter\def\csname GW230708_071859_PYCBCMEETSPASTROTHRESH\endcsname{\reviewed{\it }}
\expandafter\def\csname GW230708_230935_PYCBCMEETSPASTROTHRESH\endcsname{\reviewed{}}
\expandafter\def\csname GW230709_063445_PYCBCMEETSPASTROTHRESH\endcsname{\reviewed{}}
\expandafter\def\csname GW230709_122727_PYCBCMEETSPASTROTHRESH\endcsname{\reviewed{}}
\expandafter\def\csname GW230712_090405_PYCBCMEETSPASTROTHRESH\endcsname{\reviewed{\it }}
\expandafter\def\csname GW230717_102139_PYCBCMEETSPASTROTHRESH\endcsname{\reviewed{}}
\expandafter\def\csname GW230721_222634_PYCBCMEETSPASTROTHRESH\endcsname{\reviewed{}}
\expandafter\def\csname GW230723_084820_PYCBCMEETSPASTROTHRESH\endcsname{\reviewed{}}
\expandafter\def\csname GW230723_101834_PYCBCMEETSPASTROTHRESH\endcsname{\reviewed{}}
\expandafter\def\csname GW230726_002940_PYCBCMEETSPASTROTHRESH\endcsname{\reviewed{}}
\expandafter\def\csname GW230728_083628_PYCBCMEETSPASTROTHRESH\endcsname{\reviewed{}}
\expandafter\def\csname GW230729_082317_PYCBCMEETSPASTROTHRESH\endcsname{\reviewed{}}
\expandafter\def\csname GW230731_215307_PYCBCMEETSPASTROTHRESH\endcsname{\reviewed{}}
\expandafter\def\csname GW230803_033412_PYCBCMEETSPASTROTHRESH\endcsname{\reviewed{}}
\expandafter\def\csname GW230805_034249_PYCBCMEETSPASTROTHRESH\endcsname{\reviewed{}}
\expandafter\def\csname GW230806_204041_PYCBCMEETSPASTROTHRESH\endcsname{\reviewed{}}
\expandafter\def\csname GW230807_205045_PYCBCMEETSPASTROTHRESH\endcsname{\reviewed{}}
\expandafter\def\csname GW230811_032116_PYCBCMEETSPASTROTHRESH\endcsname{\reviewed{}}
\expandafter\def\csname GW230814_061920_PYCBCMEETSPASTROTHRESH\endcsname{\reviewed{}}
\expandafter\def\csname GW230814_230901_PYCBCMEETSPASTROTHRESH\endcsname{\reviewed{}}
\expandafter\def\csname GW230817_212349_PYCBCMEETSPASTROTHRESH\endcsname{\reviewed{}}
\expandafter\def\csname GW230819_171910_PYCBCMEETSPASTROTHRESH\endcsname{\reviewed{}}
\expandafter\def\csname GW230820_212515_PYCBCMEETSPASTROTHRESH\endcsname{\reviewed{}}
\expandafter\def\csname GW230822_230337_PYCBCMEETSPASTROTHRESH\endcsname{\reviewed{}}
\expandafter\def\csname GW230823_142524_PYCBCMEETSPASTROTHRESH\endcsname{\reviewed{\it }}
\expandafter\def\csname GW230824_033047_PYCBCMEETSPASTROTHRESH\endcsname{\reviewed{}}
\expandafter\def\csname GW230824_135331_PYCBCMEETSPASTROTHRESH\endcsname{\reviewed{}}
\expandafter\def\csname GW230825_041334_PYCBCMEETSPASTROTHRESH\endcsname{\reviewed{}}
\expandafter\def\csname GW230830_064744_PYCBCMEETSPASTROTHRESH\endcsname{\reviewed{}}
\expandafter\def\csname GW230831_015414_PYCBCMEETSPASTROTHRESH\endcsname{\reviewed{}}
\expandafter\def\csname GW230831_134621_PYCBCMEETSPASTROTHRESH\endcsname{\reviewed{}}
\expandafter\def\csname GW230902_122814_PYCBCMEETSPASTROTHRESH\endcsname{\reviewed{}}
\expandafter\def\csname GW230902_150325_PYCBCMEETSPASTROTHRESH\endcsname{\reviewed{}}
\expandafter\def\csname GW230902_172430_PYCBCMEETSPASTROTHRESH\endcsname{\reviewed{}}
\expandafter\def\csname GW230902_224555_PYCBCMEETSPASTROTHRESH\endcsname{\reviewed{}}
\expandafter\def\csname GW230904_051013_PYCBCMEETSPASTROTHRESH\endcsname{\reviewed{}}
\expandafter\def\csname GW230904_152545_PYCBCMEETSPASTROTHRESH\endcsname{\reviewed{}}
\expandafter\def\csname GW230911_195324_PYCBCMEETSPASTROTHRESH\endcsname{\reviewed{}}
\expandafter\def\csname GW230914_111401_PYCBCMEETSPASTROTHRESH\endcsname{\reviewed{}}
\expandafter\def\csname GW230919_215712_PYCBCMEETSPASTROTHRESH\endcsname{\reviewed{}}
\expandafter\def\csname GW230920_064709_PYCBCMEETSPASTROTHRESH\endcsname{\reviewed{}}
\expandafter\def\csname GW230920_071124_PYCBCMEETSPASTROTHRESH\endcsname{\reviewed{}}
\expandafter\def\csname GW230922_020344_PYCBCMEETSPASTROTHRESH\endcsname{\reviewed{}}
\expandafter\def\csname GW230922_040658_PYCBCMEETSPASTROTHRESH\endcsname{\reviewed{}}
\expandafter\def\csname GW230924_124453_PYCBCMEETSPASTROTHRESH\endcsname{\reviewed{}}
\expandafter\def\csname GW230925_143957_PYCBCMEETSPASTROTHRESH\endcsname{\reviewed{}}
\expandafter\def\csname GW230927_043729_PYCBCMEETSPASTROTHRESH\endcsname{\reviewed{}}
\expandafter\def\csname GW230927_153832_PYCBCMEETSPASTROTHRESH\endcsname{\reviewed{}}
\expandafter\def\csname GW230928_215827_PYCBCMEETSPASTROTHRESH\endcsname{\reviewed{}}
\expandafter\def\csname GW230930_110730_PYCBCMEETSPASTROTHRESH\endcsname{\reviewed{}}
\expandafter\def\csname GW231001_140220_PYCBCMEETSPASTROTHRESH\endcsname{\reviewed{}}
\expandafter\def\csname GW231002_143916_PYCBCMEETSPASTROTHRESH\endcsname{\reviewed{\it }}
\expandafter\def\csname GW231004_232346_PYCBCMEETSPASTROTHRESH\endcsname{\reviewed{}}
\expandafter\def\csname GW231005_021030_PYCBCMEETSPASTROTHRESH\endcsname{\reviewed{}}
\expandafter\def\csname GW231005_091549_PYCBCMEETSPASTROTHRESH\endcsname{\reviewed{}}
\expandafter\def\csname GW231005_144455_PYCBCMEETSPASTROTHRESH\endcsname{\reviewed{}}
\expandafter\def\csname GW231007_134720_PYCBCMEETSPASTROTHRESH\endcsname{\reviewed{}}
\expandafter\def\csname GW231008_142521_PYCBCMEETSPASTROTHRESH\endcsname{\reviewed{}}
\expandafter\def\csname GW231013_135504_PYCBCMEETSPASTROTHRESH\endcsname{\reviewed{}}
\expandafter\def\csname GW231014_040532_PYCBCMEETSPASTROTHRESH\endcsname{\reviewed{}}
\expandafter\def\csname GW231018_233037_PYCBCMEETSPASTROTHRESH\endcsname{\reviewed{\it }}
\expandafter\def\csname GW231020_142947_PYCBCMEETSPASTROTHRESH\endcsname{\reviewed{}}
\expandafter\def\csname GW231024_023603_PYCBCMEETSPASTROTHRESH\endcsname{\reviewed{}}
\expandafter\def\csname GW231025_142306_PYCBCMEETSPASTROTHRESH\endcsname{\reviewed{}}
\expandafter\def\csname GW231026_130704_PYCBCMEETSPASTROTHRESH\endcsname{\reviewed{}}
\expandafter\def\csname GW231028_153006_PYCBCMEETSPASTROTHRESH\endcsname{\reviewed{}}
\expandafter\def\csname GW231029_111508_PYCBCMEETSPASTROTHRESH\endcsname{\reviewed{}}
\expandafter\def\csname GW231102_052214_PYCBCMEETSPASTROTHRESH\endcsname{\reviewed{}}
\expandafter\def\csname GW231102_071736_PYCBCMEETSPASTROTHRESH\endcsname{\reviewed{}}
\expandafter\def\csname GW231102_232433_PYCBCMEETSPASTROTHRESH\endcsname{\reviewed{}}
\expandafter\def\csname GW231104_133418_PYCBCMEETSPASTROTHRESH\endcsname{\reviewed{}}
\expandafter\def\csname GW231108_125142_PYCBCMEETSPASTROTHRESH\endcsname{\reviewed{}}
\expandafter\def\csname GW231110_040320_PYCBCMEETSPASTROTHRESH\endcsname{\reviewed{}}
\expandafter\def\csname GW231113_062050_PYCBCMEETSPASTROTHRESH\endcsname{\reviewed{\it }}
\expandafter\def\csname GW231113_112825_PYCBCMEETSPASTROTHRESH\endcsname{\reviewed{}}
\expandafter\def\csname GW231113_122623_PYCBCMEETSPASTROTHRESH\endcsname{\reviewed{}}
\expandafter\def\csname GW231113_150041_PYCBCMEETSPASTROTHRESH\endcsname{\reviewed{}}
\expandafter\def\csname GW231113_200417_PYCBCMEETSPASTROTHRESH\endcsname{\reviewed{}}
\expandafter\def\csname GW231114_043211_PYCBCMEETSPASTROTHRESH\endcsname{\reviewed{}}
\expandafter\def\csname GW231118_005626_PYCBCMEETSPASTROTHRESH\endcsname{\reviewed{}}
\expandafter\def\csname GW231118_071402_PYCBCMEETSPASTROTHRESH\endcsname{\reviewed{}}
\expandafter\def\csname GW231118_090602_PYCBCMEETSPASTROTHRESH\endcsname{\reviewed{}}
\expandafter\def\csname GW231119_075248_PYCBCMEETSPASTROTHRESH\endcsname{\reviewed{}}
\expandafter\def\csname GW231120_022103_PYCBCMEETSPASTROTHRESH\endcsname{\reviewed{}}
\expandafter\def\csname GW231123_135430_PYCBCMEETSPASTROTHRESH\endcsname{\reviewed{}}
\expandafter\def\csname GW231126_010928_PYCBCMEETSPASTROTHRESH\endcsname{\reviewed{}}
\expandafter\def\csname GW231127_061546_PYCBCMEETSPASTROTHRESH\endcsname{\reviewed{\it }}
\expandafter\def\csname GW231127_165300_PYCBCMEETSPASTROTHRESH\endcsname{\reviewed{}}
\expandafter\def\csname GW231129_081745_PYCBCMEETSPASTROTHRESH\endcsname{\reviewed{}}
\expandafter\def\csname GW231204_090648_PYCBCMEETSPASTROTHRESH\endcsname{\reviewed{}}
\expandafter\def\csname GW231206_010629_PYCBCMEETSPASTROTHRESH\endcsname{\reviewed{\it }}
\expandafter\def\csname GW231206_233134_PYCBCMEETSPASTROTHRESH\endcsname{\reviewed{}}
\expandafter\def\csname GW231206_233901_PYCBCMEETSPASTROTHRESH\endcsname{\reviewed{}}
\expandafter\def\csname GW231213_111417_PYCBCMEETSPASTROTHRESH\endcsname{\reviewed{}}
\expandafter\def\csname GW231220_173406_PYCBCMEETSPASTROTHRESH\endcsname{\reviewed{}}
\expandafter\def\csname GW231221_135041_PYCBCMEETSPASTROTHRESH\endcsname{\reviewed{\it }}
\expandafter\def\csname GW231223_032836_PYCBCMEETSPASTROTHRESH\endcsname{\reviewed{}}
\expandafter\def\csname GW231223_075055_PYCBCMEETSPASTROTHRESH\endcsname{\reviewed{}}
\expandafter\def\csname GW231223_202619_PYCBCMEETSPASTROTHRESH\endcsname{\reviewed{}}
\expandafter\def\csname GW231224_024321_PYCBCMEETSPASTROTHRESH\endcsname{\reviewed{}}
\expandafter\def\csname GW231226_101520_PYCBCMEETSPASTROTHRESH\endcsname{\reviewed{}}
\expandafter\def\csname GW231230_170116_PYCBCMEETSPASTROTHRESH\endcsname{\reviewed{}}
\expandafter\def\csname GW231231_120147_PYCBCMEETSPASTROTHRESH\endcsname{\reviewed{}}
\expandafter\def\csname GW231231_154016_PYCBCMEETSPASTROTHRESH\endcsname{\reviewed{}}
\expandafter\def\csname GW240104_164932_PYCBCMEETSPASTROTHRESH\endcsname{\reviewed{}}
\expandafter\def\csname GW240105_151143_PYCBCMEETSPASTROTHRESH\endcsname{\reviewed{}}
\expandafter\def\csname GW240107_013215_PYCBCMEETSPASTROTHRESH\endcsname{\reviewed{}}
\expandafter\def\csname GW240109_050431_PYCBCMEETSPASTROTHRESH\endcsname{\reviewed{}}

\expandafter\def\csname GW230517_044807_PYCBCPBBH\endcsname{\reviewed{\text{--}}}
\expandafter\def\csname GW230518_125908_PYCBCPBBH\endcsname{\reviewed{0.04}}
\expandafter\def\csname GW230528_145129_PYCBCPBBH\endcsname{\reviewed{\text{--}}}
\expandafter\def\csname GW230529_181500_PYCBCPBBH\endcsname{\reviewed{\ensuremath{<0.01}}}
\expandafter\def\csname GW230531_141100_PYCBCPBBH\endcsname{\reviewed{0.72}}
\expandafter\def\csname GW230601_224134_PYCBCPBBH\endcsname{\reviewed{\ensuremath{>0.99}}}
\expandafter\def\csname GW230603_174756_PYCBCPBBH\endcsname{\reviewed{0.79}}
\expandafter\def\csname GW230605_065343_PYCBCPBBH\endcsname{\reviewed{\ensuremath{>0.99}}}
\expandafter\def\csname GW230606_004305_PYCBCPBBH\endcsname{\reviewed{\ensuremath{>0.99}}}
\expandafter\def\csname GW230606_024545_PYCBCPBBH\endcsname{\reviewed{0.88}}
\expandafter\def\csname GW230606_065320_PYCBCPBBH\endcsname{\reviewed{\text{--}}}
\expandafter\def\csname GW230608_205047_PYCBCPBBH\endcsname{\reviewed{\text{--}}}
\expandafter\def\csname GW230609_010824_PYCBCPBBH\endcsname{\reviewed{0.85}}
\expandafter\def\csname GW230609_064958_PYCBCPBBH\endcsname{\reviewed{\ensuremath{>0.99}}}
\expandafter\def\csname GW230610_061439_PYCBCPBBH\endcsname{\reviewed{\text{--}}}
\expandafter\def\csname GW230615_160825_PYCBCPBBH\endcsname{\reviewed{\text{--}}}
\expandafter\def\csname GW230618_102550_PYCBCPBBH\endcsname{\reviewed{0.60}}
\expandafter\def\csname GW230624_113103_PYCBCPBBH\endcsname{\reviewed{\ensuremath{>0.99}}}
\expandafter\def\csname GW230624_214944_PYCBCPBBH\endcsname{\reviewed{0.74}}
\expandafter\def\csname GW230625_211655_PYCBCPBBH\endcsname{\reviewed{0.61}}
\expandafter\def\csname GW230627_015337_PYCBCPBBH\endcsname{\reviewed{0.50}}
\expandafter\def\csname GW230628_231200_PYCBCPBBH\endcsname{\reviewed{\ensuremath{>0.99}}}
\expandafter\def\csname GW230630_070659_PYCBCPBBH\endcsname{\reviewed{\text{--}}}
\expandafter\def\csname GW230630_125806_PYCBCPBBH\endcsname{\reviewed{\ensuremath{>0.99}}}
\expandafter\def\csname GW230630_234532_PYCBCPBBH\endcsname{\reviewed{0.67}}
\expandafter\def\csname GW230702_162025_PYCBCPBBH\endcsname{\reviewed{\text{--}}}
\expandafter\def\csname GW230702_185453_PYCBCPBBH\endcsname{\reviewed{\ensuremath{>0.99}}}
\expandafter\def\csname GW230704_021211_PYCBCPBBH\endcsname{\reviewed{\ensuremath{>0.99}}}
\expandafter\def\csname GW230704_212616_PYCBCPBBH\endcsname{\reviewed{\text{--}}}
\expandafter\def\csname GW230706_104333_PYCBCPBBH\endcsname{\reviewed{0.99}}
\expandafter\def\csname GW230707_124047_PYCBCPBBH\endcsname{\reviewed{\ensuremath{>0.99}}}
\expandafter\def\csname GW230708_053705_PYCBCPBBH\endcsname{\reviewed{\ensuremath{>0.99}}}
\expandafter\def\csname GW230708_071859_PYCBCPBBH\endcsname{\reviewed{0.10}}
\expandafter\def\csname GW230708_230935_PYCBCPBBH\endcsname{\reviewed{\ensuremath{>0.99}}}
\expandafter\def\csname GW230709_063445_PYCBCPBBH\endcsname{\reviewed{0.80}}
\expandafter\def\csname GW230709_122727_PYCBCPBBH\endcsname{\reviewed{\ensuremath{>0.99}}}
\expandafter\def\csname GW230712_090405_PYCBCPBBH\endcsname{\reviewed{0.17}}
\expandafter\def\csname GW230717_102139_PYCBCPBBH\endcsname{\reviewed{0.67}}
\expandafter\def\csname GW230721_222634_PYCBCPBBH\endcsname{\reviewed{\text{--}}}
\expandafter\def\csname GW230723_084820_PYCBCPBBH\endcsname{\reviewed{\text{--}}}
\expandafter\def\csname GW230723_101834_PYCBCPBBH\endcsname{\reviewed{\ensuremath{>0.99}}}
\expandafter\def\csname GW230726_002940_PYCBCPBBH\endcsname{\reviewed{0.68}}
\expandafter\def\csname GW230728_083628_PYCBCPBBH\endcsname{\reviewed{\text{--}}}
\expandafter\def\csname GW230729_082317_PYCBCPBBH\endcsname{\reviewed{0.74}}
\expandafter\def\csname GW230731_215307_PYCBCPBBH\endcsname{\reviewed{0.81}}
\expandafter\def\csname GW230803_033412_PYCBCPBBH\endcsname{\reviewed{\ensuremath{>0.99}}}
\expandafter\def\csname GW230805_034249_PYCBCPBBH\endcsname{\reviewed{\ensuremath{>0.99}}}
\expandafter\def\csname GW230806_204041_PYCBCPBBH\endcsname{\reviewed{\ensuremath{>0.99}}}
\expandafter\def\csname GW230807_205045_PYCBCPBBH\endcsname{\reviewed{\text{--}}}
\expandafter\def\csname GW230811_032116_PYCBCPBBH\endcsname{\reviewed{\ensuremath{>0.99}}}
\expandafter\def\csname GW230814_061920_PYCBCPBBH\endcsname{\reviewed{\ensuremath{>0.99}}}
\expandafter\def\csname GW230814_230901_PYCBCPBBH\endcsname{\reviewed{\ensuremath{>0.99}}}
\expandafter\def\csname GW230817_212349_PYCBCPBBH\endcsname{\reviewed{0.86}}
\expandafter\def\csname GW230819_171910_PYCBCPBBH\endcsname{\reviewed{0.82}}
\expandafter\def\csname GW230820_212515_PYCBCPBBH\endcsname{\reviewed{0.97}}
\expandafter\def\csname GW230822_230337_PYCBCPBBH\endcsname{\reviewed{0.86}}
\expandafter\def\csname GW230823_142524_PYCBCPBBH\endcsname{\reviewed{0.10}}
\expandafter\def\csname GW230824_033047_PYCBCPBBH\endcsname{\reviewed{\ensuremath{>0.99}}}
\expandafter\def\csname GW230824_135331_PYCBCPBBH\endcsname{\reviewed{\text{--}}}
\expandafter\def\csname GW230825_041334_PYCBCPBBH\endcsname{\reviewed{0.98}}
\expandafter\def\csname GW230830_064744_PYCBCPBBH\endcsname{\reviewed{\text{--}}}
\expandafter\def\csname GW230831_015414_PYCBCPBBH\endcsname{\reviewed{\ensuremath{>0.99}}}
\expandafter\def\csname GW230831_134621_PYCBCPBBH\endcsname{\reviewed{0.68}}
\expandafter\def\csname GW230902_122814_PYCBCPBBH\endcsname{\reviewed{\text{--}}}
\expandafter\def\csname GW230902_150325_PYCBCPBBH\endcsname{\reviewed{\text{--}}}
\expandafter\def\csname GW230902_172430_PYCBCPBBH\endcsname{\reviewed{0.52}}
\expandafter\def\csname GW230902_224555_PYCBCPBBH\endcsname{\reviewed{0.51}}
\expandafter\def\csname GW230904_051013_PYCBCPBBH\endcsname{\reviewed{0.71}}
\expandafter\def\csname GW230904_152545_PYCBCPBBH\endcsname{\reviewed{\ensuremath{<0.01}}}
\expandafter\def\csname GW230911_195324_PYCBCPBBH\endcsname{\reviewed{\ensuremath{>0.99}}}
\expandafter\def\csname GW230914_111401_PYCBCPBBH\endcsname{\reviewed{\ensuremath{>0.99}}}
\expandafter\def\csname GW230919_215712_PYCBCPBBH\endcsname{\reviewed{\ensuremath{>0.99}}}
\expandafter\def\csname GW230920_064709_PYCBCPBBH\endcsname{\reviewed{0.15}}
\expandafter\def\csname GW230920_071124_PYCBCPBBH\endcsname{\reviewed{\ensuremath{>0.99}}}
\expandafter\def\csname GW230922_020344_PYCBCPBBH\endcsname{\reviewed{\ensuremath{>0.99}}}
\expandafter\def\csname GW230922_040658_PYCBCPBBH\endcsname{\reviewed{\ensuremath{>0.99}}}
\expandafter\def\csname GW230924_124453_PYCBCPBBH\endcsname{\reviewed{\ensuremath{>0.99}}}
\expandafter\def\csname GW230925_143957_PYCBCPBBH\endcsname{\reviewed{\text{--}}}
\expandafter\def\csname GW230927_043729_PYCBCPBBH\endcsname{\reviewed{\ensuremath{>0.99}}}
\expandafter\def\csname GW230927_153832_PYCBCPBBH\endcsname{\reviewed{\ensuremath{>0.99}}}
\expandafter\def\csname GW230928_215827_PYCBCPBBH\endcsname{\reviewed{\ensuremath{>0.99}}}
\expandafter\def\csname GW230930_110730_PYCBCPBBH\endcsname{\reviewed{\ensuremath{>0.99}}}
\expandafter\def\csname GW231001_140220_PYCBCPBBH\endcsname{\reviewed{\ensuremath{>0.99}}}
\expandafter\def\csname GW231002_143916_PYCBCPBBH\endcsname{\reviewed{0.04}}
\expandafter\def\csname GW231004_232346_PYCBCPBBH\endcsname{\reviewed{\text{--}}}
\expandafter\def\csname GW231005_021030_PYCBCPBBH\endcsname{\reviewed{\ensuremath{>0.99}}}
\expandafter\def\csname GW231005_091549_PYCBCPBBH\endcsname{\reviewed{0.96}}
\expandafter\def\csname GW231005_144455_PYCBCPBBH\endcsname{\reviewed{0.52}}
\expandafter\def\csname GW231007_134720_PYCBCPBBH\endcsname{\reviewed{\text{--}}}
\expandafter\def\csname GW231008_142521_PYCBCPBBH\endcsname{\reviewed{\ensuremath{>0.99}}}
\expandafter\def\csname GW231013_135504_PYCBCPBBH\endcsname{\reviewed{0.10}}
\expandafter\def\csname GW231014_040532_PYCBCPBBH\endcsname{\reviewed{0.96}}
\expandafter\def\csname GW231018_233037_PYCBCPBBH\endcsname{\reviewed{0.24}}
\expandafter\def\csname GW231020_142947_PYCBCPBBH\endcsname{\reviewed{0.90}}
\expandafter\def\csname GW231024_023603_PYCBCPBBH\endcsname{\reviewed{\text{--}}}
\expandafter\def\csname GW231025_142306_PYCBCPBBH\endcsname{\reviewed{\text{--}}}
\expandafter\def\csname GW231026_130704_PYCBCPBBH\endcsname{\reviewed{0.95}}
\expandafter\def\csname GW231028_153006_PYCBCPBBH\endcsname{\reviewed{\ensuremath{>0.99}}}
\expandafter\def\csname GW231029_111508_PYCBCPBBH\endcsname{\reviewed{\text{--}}}
\expandafter\def\csname GW231102_052214_PYCBCPBBH\endcsname{\reviewed{\text{--}}}
\expandafter\def\csname GW231102_071736_PYCBCPBBH\endcsname{\reviewed{0.78}}
\expandafter\def\csname GW231102_232433_PYCBCPBBH\endcsname{\reviewed{\text{--}}}
\expandafter\def\csname GW231104_133418_PYCBCPBBH\endcsname{\reviewed{\ensuremath{>0.99}}}
\expandafter\def\csname GW231108_125142_PYCBCPBBH\endcsname{\reviewed{\ensuremath{>0.99}}}
\expandafter\def\csname GW231110_040320_PYCBCPBBH\endcsname{\reviewed{\ensuremath{>0.99}}}
\expandafter\def\csname GW231113_062050_PYCBCPBBH\endcsname{\reviewed{0.07}}
\expandafter\def\csname GW231113_112825_PYCBCPBBH\endcsname{\reviewed{\text{--}}}
\expandafter\def\csname GW231113_122623_PYCBCPBBH\endcsname{\reviewed{\ensuremath{>0.99}}}
\expandafter\def\csname GW231113_150041_PYCBCPBBH\endcsname{\reviewed{0.97}}
\expandafter\def\csname GW231113_200417_PYCBCPBBH\endcsname{\reviewed{0.83}}
\expandafter\def\csname GW231114_043211_PYCBCPBBH\endcsname{\reviewed{\ensuremath{>0.99}}}
\expandafter\def\csname GW231118_005626_PYCBCPBBH\endcsname{\reviewed{\ensuremath{>0.99}}}
\expandafter\def\csname GW231118_071402_PYCBCPBBH\endcsname{\reviewed{\ensuremath{>0.99}}}
\expandafter\def\csname GW231118_090602_PYCBCPBBH\endcsname{\reviewed{0.92}}
\expandafter\def\csname GW231119_075248_PYCBCPBBH\endcsname{\reviewed{\ensuremath{>0.99}}}
\expandafter\def\csname GW231120_022103_PYCBCPBBH\endcsname{\reviewed{0.63}}
\expandafter\def\csname GW231123_135430_PYCBCPBBH\endcsname{\reviewed{\ensuremath{>0.99}}}
\expandafter\def\csname GW231126_010928_PYCBCPBBH\endcsname{\reviewed{0.86}}
\expandafter\def\csname GW231127_061546_PYCBCPBBH\endcsname{\reviewed{0.10}}
\expandafter\def\csname GW231127_165300_PYCBCPBBH\endcsname{\reviewed{0.98}}
\expandafter\def\csname GW231129_081745_PYCBCPBBH\endcsname{\reviewed{0.97}}
\expandafter\def\csname GW231204_090648_PYCBCPBBH\endcsname{\reviewed{\text{--}}}
\expandafter\def\csname GW231206_010629_PYCBCPBBH\endcsname{\reviewed{0.31}}
\expandafter\def\csname GW231206_233134_PYCBCPBBH\endcsname{\reviewed{\ensuremath{>0.99}}}
\expandafter\def\csname GW231206_233901_PYCBCPBBH\endcsname{\reviewed{\ensuremath{>0.99}}}
\expandafter\def\csname GW231213_111417_PYCBCPBBH\endcsname{\reviewed{\ensuremath{>0.99}}}
\expandafter\def\csname GW231220_173406_PYCBCPBBH\endcsname{\reviewed{0.83}}
\expandafter\def\csname GW231221_135041_PYCBCPBBH\endcsname{\reviewed{0.11}}
\expandafter\def\csname GW231223_032836_PYCBCPBBH\endcsname{\reviewed{\ensuremath{>0.99}}}
\expandafter\def\csname GW231223_075055_PYCBCPBBH\endcsname{\reviewed{0.71}}
\expandafter\def\csname GW231223_202619_PYCBCPBBH\endcsname{\reviewed{0.91}}
\expandafter\def\csname GW231224_024321_PYCBCPBBH\endcsname{\reviewed{0.70}}
\expandafter\def\csname GW231226_101520_PYCBCPBBH\endcsname{\reviewed{\ensuremath{>0.99}}}
\expandafter\def\csname GW231230_170116_PYCBCPBBH\endcsname{\reviewed{\text{--}}}
\expandafter\def\csname GW231231_120147_PYCBCPBBH\endcsname{\reviewed{0.86}}
\expandafter\def\csname GW231231_154016_PYCBCPBBH\endcsname{\reviewed{\ensuremath{>0.99}}}
\expandafter\def\csname GW240104_164932_PYCBCPBBH\endcsname{\reviewed{\ensuremath{>0.99}}}
\expandafter\def\csname GW240105_151143_PYCBCPBBH\endcsname{\reviewed{0.36}}
\expandafter\def\csname GW240107_013215_PYCBCPBBH\endcsname{\reviewed{\ensuremath{>0.99}}}
\expandafter\def\csname GW240109_050431_PYCBCPBBH\endcsname{\reviewed{\ensuremath{>0.99}}}

\expandafter\def\csname GW230517_044807_PYCBCPBNS\endcsname{\reviewed{\text{--}}}
\expandafter\def\csname GW230518_125908_PYCBCPBNS\endcsname{\reviewed{\ensuremath{<0.01}}}
\expandafter\def\csname GW230528_145129_PYCBCPBNS\endcsname{\reviewed{\text{--}}}
\expandafter\def\csname GW230529_181500_PYCBCPBNS\endcsname{\reviewed{0.33}}
\expandafter\def\csname GW230531_141100_PYCBCPBNS\endcsname{\reviewed{\ensuremath{<0.01}}}
\expandafter\def\csname GW230601_224134_PYCBCPBNS\endcsname{\reviewed{\ensuremath{<0.01}}}
\expandafter\def\csname GW230603_174756_PYCBCPBNS\endcsname{\reviewed{\ensuremath{<0.01}}}
\expandafter\def\csname GW230605_065343_PYCBCPBNS\endcsname{\reviewed{\ensuremath{<0.01}}}
\expandafter\def\csname GW230606_004305_PYCBCPBNS\endcsname{\reviewed{\ensuremath{<0.01}}}
\expandafter\def\csname GW230606_024545_PYCBCPBNS\endcsname{\reviewed{\ensuremath{<0.01}}}
\expandafter\def\csname GW230606_065320_PYCBCPBNS\endcsname{\reviewed{\text{--}}}
\expandafter\def\csname GW230608_205047_PYCBCPBNS\endcsname{\reviewed{\text{--}}}
\expandafter\def\csname GW230609_010824_PYCBCPBNS\endcsname{\reviewed{\ensuremath{<0.01}}}
\expandafter\def\csname GW230609_064958_PYCBCPBNS\endcsname{\reviewed{\ensuremath{<0.01}}}
\expandafter\def\csname GW230610_061439_PYCBCPBNS\endcsname{\reviewed{\text{--}}}
\expandafter\def\csname GW230615_160825_PYCBCPBNS\endcsname{\reviewed{\text{--}}}
\expandafter\def\csname GW230618_102550_PYCBCPBNS\endcsname{\reviewed{\ensuremath{<0.01}}}
\expandafter\def\csname GW230624_113103_PYCBCPBNS\endcsname{\reviewed{\ensuremath{<0.01}}}
\expandafter\def\csname GW230624_214944_PYCBCPBNS\endcsname{\reviewed{\ensuremath{<0.01}}}
\expandafter\def\csname GW230625_211655_PYCBCPBNS\endcsname{\reviewed{\ensuremath{<0.01}}}
\expandafter\def\csname GW230627_015337_PYCBCPBNS\endcsname{\reviewed{\ensuremath{<0.01}}}
\expandafter\def\csname GW230628_231200_PYCBCPBNS\endcsname{\reviewed{\ensuremath{<0.01}}}
\expandafter\def\csname GW230630_070659_PYCBCPBNS\endcsname{\reviewed{\text{--}}}
\expandafter\def\csname GW230630_125806_PYCBCPBNS\endcsname{\reviewed{\ensuremath{<0.01}}}
\expandafter\def\csname GW230630_234532_PYCBCPBNS\endcsname{\reviewed{\ensuremath{<0.01}}}
\expandafter\def\csname GW230702_162025_PYCBCPBNS\endcsname{\reviewed{\text{--}}}
\expandafter\def\csname GW230702_185453_PYCBCPBNS\endcsname{\reviewed{\ensuremath{<0.01}}}
\expandafter\def\csname GW230704_021211_PYCBCPBNS\endcsname{\reviewed{\ensuremath{<0.01}}}
\expandafter\def\csname GW230704_212616_PYCBCPBNS\endcsname{\reviewed{\text{--}}}
\expandafter\def\csname GW230706_104333_PYCBCPBNS\endcsname{\reviewed{\ensuremath{<0.01}}}
\expandafter\def\csname GW230707_124047_PYCBCPBNS\endcsname{\reviewed{\ensuremath{<0.01}}}
\expandafter\def\csname GW230708_053705_PYCBCPBNS\endcsname{\reviewed{\ensuremath{<0.01}}}
\expandafter\def\csname GW230708_071859_PYCBCPBNS\endcsname{\reviewed{\ensuremath{<0.01}}}
\expandafter\def\csname GW230708_230935_PYCBCPBNS\endcsname{\reviewed{\ensuremath{<0.01}}}
\expandafter\def\csname GW230709_063445_PYCBCPBNS\endcsname{\reviewed{\ensuremath{<0.01}}}
\expandafter\def\csname GW230709_122727_PYCBCPBNS\endcsname{\reviewed{\ensuremath{<0.01}}}
\expandafter\def\csname GW230712_090405_PYCBCPBNS\endcsname{\reviewed{\ensuremath{<0.01}}}
\expandafter\def\csname GW230717_102139_PYCBCPBNS\endcsname{\reviewed{\ensuremath{<0.01}}}
\expandafter\def\csname GW230721_222634_PYCBCPBNS\endcsname{\reviewed{\text{--}}}
\expandafter\def\csname GW230723_084820_PYCBCPBNS\endcsname{\reviewed{\text{--}}}
\expandafter\def\csname GW230723_101834_PYCBCPBNS\endcsname{\reviewed{\ensuremath{<0.01}}}
\expandafter\def\csname GW230726_002940_PYCBCPBNS\endcsname{\reviewed{\ensuremath{<0.01}}}
\expandafter\def\csname GW230728_083628_PYCBCPBNS\endcsname{\reviewed{\text{--}}}
\expandafter\def\csname GW230729_082317_PYCBCPBNS\endcsname{\reviewed{\ensuremath{<0.01}}}
\expandafter\def\csname GW230731_215307_PYCBCPBNS\endcsname{\reviewed{\ensuremath{<0.01}}}
\expandafter\def\csname GW230803_033412_PYCBCPBNS\endcsname{\reviewed{\ensuremath{<0.01}}}
\expandafter\def\csname GW230805_034249_PYCBCPBNS\endcsname{\reviewed{\ensuremath{<0.01}}}
\expandafter\def\csname GW230806_204041_PYCBCPBNS\endcsname{\reviewed{\ensuremath{<0.01}}}
\expandafter\def\csname GW230807_205045_PYCBCPBNS\endcsname{\reviewed{\text{--}}}
\expandafter\def\csname GW230811_032116_PYCBCPBNS\endcsname{\reviewed{\ensuremath{<0.01}}}
\expandafter\def\csname GW230814_061920_PYCBCPBNS\endcsname{\reviewed{\ensuremath{<0.01}}}
\expandafter\def\csname GW230814_230901_PYCBCPBNS\endcsname{\reviewed{\ensuremath{<0.01}}}
\expandafter\def\csname GW230817_212349_PYCBCPBNS\endcsname{\reviewed{\ensuremath{<0.01}}}
\expandafter\def\csname GW230819_171910_PYCBCPBNS\endcsname{\reviewed{\ensuremath{<0.01}}}
\expandafter\def\csname GW230820_212515_PYCBCPBNS\endcsname{\reviewed{\ensuremath{<0.01}}}
\expandafter\def\csname GW230822_230337_PYCBCPBNS\endcsname{\reviewed{\ensuremath{<0.01}}}
\expandafter\def\csname GW230823_142524_PYCBCPBNS\endcsname{\reviewed{\ensuremath{<0.01}}}
\expandafter\def\csname GW230824_033047_PYCBCPBNS\endcsname{\reviewed{\ensuremath{<0.01}}}
\expandafter\def\csname GW230824_135331_PYCBCPBNS\endcsname{\reviewed{\text{--}}}
\expandafter\def\csname GW230825_041334_PYCBCPBNS\endcsname{\reviewed{\ensuremath{<0.01}}}
\expandafter\def\csname GW230830_064744_PYCBCPBNS\endcsname{\reviewed{\text{--}}}
\expandafter\def\csname GW230831_015414_PYCBCPBNS\endcsname{\reviewed{\ensuremath{<0.01}}}
\expandafter\def\csname GW230831_134621_PYCBCPBNS\endcsname{\reviewed{\ensuremath{<0.01}}}
\expandafter\def\csname GW230902_122814_PYCBCPBNS\endcsname{\reviewed{\text{--}}}
\expandafter\def\csname GW230902_150325_PYCBCPBNS\endcsname{\reviewed{\text{--}}}
\expandafter\def\csname GW230902_172430_PYCBCPBNS\endcsname{\reviewed{\ensuremath{<0.01}}}
\expandafter\def\csname GW230902_224555_PYCBCPBNS\endcsname{\reviewed{\ensuremath{<0.01}}}
\expandafter\def\csname GW230904_051013_PYCBCPBNS\endcsname{\reviewed{\ensuremath{<0.01}}}
\expandafter\def\csname GW230904_152545_PYCBCPBNS\endcsname{\reviewed{0.02}}
\expandafter\def\csname GW230911_195324_PYCBCPBNS\endcsname{\reviewed{\ensuremath{<0.01}}}
\expandafter\def\csname GW230914_111401_PYCBCPBNS\endcsname{\reviewed{\ensuremath{<0.01}}}
\expandafter\def\csname GW230919_215712_PYCBCPBNS\endcsname{\reviewed{\ensuremath{<0.01}}}
\expandafter\def\csname GW230920_064709_PYCBCPBNS\endcsname{\reviewed{\ensuremath{<0.01}}}
\expandafter\def\csname GW230920_071124_PYCBCPBNS\endcsname{\reviewed{\ensuremath{<0.01}}}
\expandafter\def\csname GW230922_020344_PYCBCPBNS\endcsname{\reviewed{\ensuremath{<0.01}}}
\expandafter\def\csname GW230922_040658_PYCBCPBNS\endcsname{\reviewed{\ensuremath{<0.01}}}
\expandafter\def\csname GW230924_124453_PYCBCPBNS\endcsname{\reviewed{\ensuremath{<0.01}}}
\expandafter\def\csname GW230925_143957_PYCBCPBNS\endcsname{\reviewed{\text{--}}}
\expandafter\def\csname GW230927_043729_PYCBCPBNS\endcsname{\reviewed{\ensuremath{<0.01}}}
\expandafter\def\csname GW230927_153832_PYCBCPBNS\endcsname{\reviewed{\ensuremath{<0.01}}}
\expandafter\def\csname GW230928_215827_PYCBCPBNS\endcsname{\reviewed{\ensuremath{<0.01}}}
\expandafter\def\csname GW230930_110730_PYCBCPBNS\endcsname{\reviewed{\ensuremath{<0.01}}}
\expandafter\def\csname GW231001_140220_PYCBCPBNS\endcsname{\reviewed{\ensuremath{<0.01}}}
\expandafter\def\csname GW231002_143916_PYCBCPBNS\endcsname{\reviewed{\ensuremath{<0.01}}}
\expandafter\def\csname GW231004_232346_PYCBCPBNS\endcsname{\reviewed{\text{--}}}
\expandafter\def\csname GW231005_021030_PYCBCPBNS\endcsname{\reviewed{\ensuremath{<0.01}}}
\expandafter\def\csname GW231005_091549_PYCBCPBNS\endcsname{\reviewed{\ensuremath{<0.01}}}
\expandafter\def\csname GW231005_144455_PYCBCPBNS\endcsname{\reviewed{\ensuremath{<0.01}}}
\expandafter\def\csname GW231007_134720_PYCBCPBNS\endcsname{\reviewed{\text{--}}}
\expandafter\def\csname GW231008_142521_PYCBCPBNS\endcsname{\reviewed{\ensuremath{<0.01}}}
\expandafter\def\csname GW231013_135504_PYCBCPBNS\endcsname{\reviewed{\ensuremath{<0.01}}}
\expandafter\def\csname GW231014_040532_PYCBCPBNS\endcsname{\reviewed{\ensuremath{<0.01}}}
\expandafter\def\csname GW231018_233037_PYCBCPBNS\endcsname{\reviewed{\ensuremath{<0.01}}}
\expandafter\def\csname GW231020_142947_PYCBCPBNS\endcsname{\reviewed{\ensuremath{<0.01}}}
\expandafter\def\csname GW231024_023603_PYCBCPBNS\endcsname{\reviewed{\text{--}}}
\expandafter\def\csname GW231025_142306_PYCBCPBNS\endcsname{\reviewed{\text{--}}}
\expandafter\def\csname GW231026_130704_PYCBCPBNS\endcsname{\reviewed{\ensuremath{<0.01}}}
\expandafter\def\csname GW231028_153006_PYCBCPBNS\endcsname{\reviewed{\ensuremath{<0.01}}}
\expandafter\def\csname GW231029_111508_PYCBCPBNS\endcsname{\reviewed{\text{--}}}
\expandafter\def\csname GW231102_052214_PYCBCPBNS\endcsname{\reviewed{\text{--}}}
\expandafter\def\csname GW231102_071736_PYCBCPBNS\endcsname{\reviewed{\ensuremath{<0.01}}}
\expandafter\def\csname GW231102_232433_PYCBCPBNS\endcsname{\reviewed{\text{--}}}
\expandafter\def\csname GW231104_133418_PYCBCPBNS\endcsname{\reviewed{\ensuremath{<0.01}}}
\expandafter\def\csname GW231108_125142_PYCBCPBNS\endcsname{\reviewed{\ensuremath{<0.01}}}
\expandafter\def\csname GW231110_040320_PYCBCPBNS\endcsname{\reviewed{\ensuremath{<0.01}}}
\expandafter\def\csname GW231113_062050_PYCBCPBNS\endcsname{\reviewed{\ensuremath{<0.01}}}
\expandafter\def\csname GW231113_112825_PYCBCPBNS\endcsname{\reviewed{\text{--}}}
\expandafter\def\csname GW231113_122623_PYCBCPBNS\endcsname{\reviewed{\ensuremath{<0.01}}}
\expandafter\def\csname GW231113_150041_PYCBCPBNS\endcsname{\reviewed{\ensuremath{<0.01}}}
\expandafter\def\csname GW231113_200417_PYCBCPBNS\endcsname{\reviewed{\ensuremath{<0.01}}}
\expandafter\def\csname GW231114_043211_PYCBCPBNS\endcsname{\reviewed{\ensuremath{<0.01}}}
\expandafter\def\csname GW231118_005626_PYCBCPBNS\endcsname{\reviewed{\ensuremath{<0.01}}}
\expandafter\def\csname GW231118_071402_PYCBCPBNS\endcsname{\reviewed{\ensuremath{<0.01}}}
\expandafter\def\csname GW231118_090602_PYCBCPBNS\endcsname{\reviewed{\ensuremath{<0.01}}}
\expandafter\def\csname GW231119_075248_PYCBCPBNS\endcsname{\reviewed{\ensuremath{<0.01}}}
\expandafter\def\csname GW231120_022103_PYCBCPBNS\endcsname{\reviewed{\ensuremath{<0.01}}}
\expandafter\def\csname GW231123_135430_PYCBCPBNS\endcsname{\reviewed{\ensuremath{<0.01}}}
\expandafter\def\csname GW231126_010928_PYCBCPBNS\endcsname{\reviewed{\ensuremath{<0.01}}}
\expandafter\def\csname GW231127_061546_PYCBCPBNS\endcsname{\reviewed{\ensuremath{<0.01}}}
\expandafter\def\csname GW231127_165300_PYCBCPBNS\endcsname{\reviewed{\ensuremath{<0.01}}}
\expandafter\def\csname GW231129_081745_PYCBCPBNS\endcsname{\reviewed{\ensuremath{<0.01}}}
\expandafter\def\csname GW231204_090648_PYCBCPBNS\endcsname{\reviewed{\text{--}}}
\expandafter\def\csname GW231206_010629_PYCBCPBNS\endcsname{\reviewed{\ensuremath{<0.01}}}
\expandafter\def\csname GW231206_233134_PYCBCPBNS\endcsname{\reviewed{\ensuremath{<0.01}}}
\expandafter\def\csname GW231206_233901_PYCBCPBNS\endcsname{\reviewed{\ensuremath{<0.01}}}
\expandafter\def\csname GW231213_111417_PYCBCPBNS\endcsname{\reviewed{\ensuremath{<0.01}}}
\expandafter\def\csname GW231220_173406_PYCBCPBNS\endcsname{\reviewed{\ensuremath{<0.01}}}
\expandafter\def\csname GW231221_135041_PYCBCPBNS\endcsname{\reviewed{\ensuremath{<0.01}}}
\expandafter\def\csname GW231223_032836_PYCBCPBNS\endcsname{\reviewed{\ensuremath{<0.01}}}
\expandafter\def\csname GW231223_075055_PYCBCPBNS\endcsname{\reviewed{\ensuremath{<0.01}}}
\expandafter\def\csname GW231223_202619_PYCBCPBNS\endcsname{\reviewed{\ensuremath{<0.01}}}
\expandafter\def\csname GW231224_024321_PYCBCPBNS\endcsname{\reviewed{\ensuremath{<0.01}}}
\expandafter\def\csname GW231226_101520_PYCBCPBNS\endcsname{\reviewed{\ensuremath{<0.01}}}
\expandafter\def\csname GW231230_170116_PYCBCPBNS\endcsname{\reviewed{\text{--}}}
\expandafter\def\csname GW231231_120147_PYCBCPBNS\endcsname{\reviewed{\ensuremath{<0.01}}}
\expandafter\def\csname GW231231_154016_PYCBCPBNS\endcsname{\reviewed{\ensuremath{<0.01}}}
\expandafter\def\csname GW240104_164932_PYCBCPBNS\endcsname{\reviewed{\ensuremath{<0.01}}}
\expandafter\def\csname GW240105_151143_PYCBCPBNS\endcsname{\reviewed{\ensuremath{<0.01}}}
\expandafter\def\csname GW240107_013215_PYCBCPBNS\endcsname{\reviewed{\ensuremath{<0.01}}}
\expandafter\def\csname GW240109_050431_PYCBCPBNS\endcsname{\reviewed{\ensuremath{<0.01}}}

\expandafter\def\csname GW230517_044807_PYCBCPNSBH\endcsname{\reviewed{\text{--}}}
\expandafter\def\csname GW230518_125908_PYCBCPNSBH\endcsname{\reviewed{0.96}}
\expandafter\def\csname GW230528_145129_PYCBCPNSBH\endcsname{\reviewed{\text{--}}}
\expandafter\def\csname GW230529_181500_PYCBCPNSBH\endcsname{\reviewed{0.67}}
\expandafter\def\csname GW230531_141100_PYCBCPNSBH\endcsname{\reviewed{\ensuremath{<0.01}}}
\expandafter\def\csname GW230601_224134_PYCBCPNSBH\endcsname{\reviewed{\ensuremath{<0.01}}}
\expandafter\def\csname GW230603_174756_PYCBCPNSBH\endcsname{\reviewed{\ensuremath{<0.01}}}
\expandafter\def\csname GW230605_065343_PYCBCPNSBH\endcsname{\reviewed{\ensuremath{<0.01}}}
\expandafter\def\csname GW230606_004305_PYCBCPNSBH\endcsname{\reviewed{\ensuremath{<0.01}}}
\expandafter\def\csname GW230606_024545_PYCBCPNSBH\endcsname{\reviewed{\ensuremath{<0.01}}}
\expandafter\def\csname GW230606_065320_PYCBCPNSBH\endcsname{\reviewed{\text{--}}}
\expandafter\def\csname GW230608_205047_PYCBCPNSBH\endcsname{\reviewed{\text{--}}}
\expandafter\def\csname GW230609_010824_PYCBCPNSBH\endcsname{\reviewed{\ensuremath{<0.01}}}
\expandafter\def\csname GW230609_064958_PYCBCPNSBH\endcsname{\reviewed{\ensuremath{<0.01}}}
\expandafter\def\csname GW230610_061439_PYCBCPNSBH\endcsname{\reviewed{\text{--}}}
\expandafter\def\csname GW230615_160825_PYCBCPNSBH\endcsname{\reviewed{\text{--}}}
\expandafter\def\csname GW230618_102550_PYCBCPNSBH\endcsname{\reviewed{\ensuremath{<0.01}}}
\expandafter\def\csname GW230624_113103_PYCBCPNSBH\endcsname{\reviewed{\ensuremath{<0.01}}}
\expandafter\def\csname GW230624_214944_PYCBCPNSBH\endcsname{\reviewed{\ensuremath{<0.01}}}
\expandafter\def\csname GW230625_211655_PYCBCPNSBH\endcsname{\reviewed{\ensuremath{<0.01}}}
\expandafter\def\csname GW230627_015337_PYCBCPNSBH\endcsname{\reviewed{0.50}}
\expandafter\def\csname GW230628_231200_PYCBCPNSBH\endcsname{\reviewed{\ensuremath{<0.01}}}
\expandafter\def\csname GW230630_070659_PYCBCPNSBH\endcsname{\reviewed{\text{--}}}
\expandafter\def\csname GW230630_125806_PYCBCPNSBH\endcsname{\reviewed{\ensuremath{<0.01}}}
\expandafter\def\csname GW230630_234532_PYCBCPNSBH\endcsname{\reviewed{0.33}}
\expandafter\def\csname GW230702_162025_PYCBCPNSBH\endcsname{\reviewed{\text{--}}}
\expandafter\def\csname GW230702_185453_PYCBCPNSBH\endcsname{\reviewed{\ensuremath{<0.01}}}
\expandafter\def\csname GW230704_021211_PYCBCPNSBH\endcsname{\reviewed{\ensuremath{<0.01}}}
\expandafter\def\csname GW230704_212616_PYCBCPNSBH\endcsname{\reviewed{\text{--}}}
\expandafter\def\csname GW230706_104333_PYCBCPNSBH\endcsname{\reviewed{\ensuremath{<0.01}}}
\expandafter\def\csname GW230707_124047_PYCBCPNSBH\endcsname{\reviewed{\ensuremath{<0.01}}}
\expandafter\def\csname GW230708_053705_PYCBCPNSBH\endcsname{\reviewed{\ensuremath{<0.01}}}
\expandafter\def\csname GW230708_071859_PYCBCPNSBH\endcsname{\reviewed{\ensuremath{<0.01}}}
\expandafter\def\csname GW230708_230935_PYCBCPNSBH\endcsname{\reviewed{\ensuremath{<0.01}}}
\expandafter\def\csname GW230709_063445_PYCBCPNSBH\endcsname{\reviewed{\ensuremath{<0.01}}}
\expandafter\def\csname GW230709_122727_PYCBCPNSBH\endcsname{\reviewed{\ensuremath{<0.01}}}
\expandafter\def\csname GW230712_090405_PYCBCPNSBH\endcsname{\reviewed{\ensuremath{<0.01}}}
\expandafter\def\csname GW230717_102139_PYCBCPNSBH\endcsname{\reviewed{\ensuremath{<0.01}}}
\expandafter\def\csname GW230721_222634_PYCBCPNSBH\endcsname{\reviewed{\text{--}}}
\expandafter\def\csname GW230723_084820_PYCBCPNSBH\endcsname{\reviewed{\text{--}}}
\expandafter\def\csname GW230723_101834_PYCBCPNSBH\endcsname{\reviewed{\ensuremath{<0.01}}}
\expandafter\def\csname GW230726_002940_PYCBCPNSBH\endcsname{\reviewed{\ensuremath{<0.01}}}
\expandafter\def\csname GW230728_083628_PYCBCPNSBH\endcsname{\reviewed{\text{--}}}
\expandafter\def\csname GW230729_082317_PYCBCPNSBH\endcsname{\reviewed{0.04}}
\expandafter\def\csname GW230731_215307_PYCBCPNSBH\endcsname{\reviewed{0.19}}
\expandafter\def\csname GW230803_033412_PYCBCPNSBH\endcsname{\reviewed{\ensuremath{<0.01}}}
\expandafter\def\csname GW230805_034249_PYCBCPNSBH\endcsname{\reviewed{\ensuremath{<0.01}}}
\expandafter\def\csname GW230806_204041_PYCBCPNSBH\endcsname{\reviewed{\ensuremath{<0.01}}}
\expandafter\def\csname GW230807_205045_PYCBCPNSBH\endcsname{\reviewed{\text{--}}}
\expandafter\def\csname GW230811_032116_PYCBCPNSBH\endcsname{\reviewed{\ensuremath{<0.01}}}
\expandafter\def\csname GW230814_061920_PYCBCPNSBH\endcsname{\reviewed{\ensuremath{<0.01}}}
\expandafter\def\csname GW230814_230901_PYCBCPNSBH\endcsname{\reviewed{\ensuremath{<0.01}}}
\expandafter\def\csname GW230817_212349_PYCBCPNSBH\endcsname{\reviewed{\ensuremath{<0.01}}}
\expandafter\def\csname GW230819_171910_PYCBCPNSBH\endcsname{\reviewed{\ensuremath{<0.01}}}
\expandafter\def\csname GW230820_212515_PYCBCPNSBH\endcsname{\reviewed{\ensuremath{<0.01}}}
\expandafter\def\csname GW230822_230337_PYCBCPNSBH\endcsname{\reviewed{\ensuremath{<0.01}}}
\expandafter\def\csname GW230823_142524_PYCBCPNSBH\endcsname{\reviewed{\ensuremath{<0.01}}}
\expandafter\def\csname GW230824_033047_PYCBCPNSBH\endcsname{\reviewed{\ensuremath{<0.01}}}
\expandafter\def\csname GW230824_135331_PYCBCPNSBH\endcsname{\reviewed{\text{--}}}
\expandafter\def\csname GW230825_041334_PYCBCPNSBH\endcsname{\reviewed{\ensuremath{<0.01}}}
\expandafter\def\csname GW230830_064744_PYCBCPNSBH\endcsname{\reviewed{\text{--}}}
\expandafter\def\csname GW230831_015414_PYCBCPNSBH\endcsname{\reviewed{\ensuremath{<0.01}}}
\expandafter\def\csname GW230831_134621_PYCBCPNSBH\endcsname{\reviewed{0.11}}
\expandafter\def\csname GW230902_122814_PYCBCPNSBH\endcsname{\reviewed{\text{--}}}
\expandafter\def\csname GW230902_150325_PYCBCPNSBH\endcsname{\reviewed{\text{--}}}
\expandafter\def\csname GW230902_172430_PYCBCPNSBH\endcsname{\reviewed{0.08}}
\expandafter\def\csname GW230902_224555_PYCBCPNSBH\endcsname{\reviewed{\ensuremath{<0.01}}}
\expandafter\def\csname GW230904_051013_PYCBCPNSBH\endcsname{\reviewed{0.29}}
\expandafter\def\csname GW230904_152545_PYCBCPNSBH\endcsname{\reviewed{0.73}}
\expandafter\def\csname GW230911_195324_PYCBCPNSBH\endcsname{\reviewed{\ensuremath{<0.01}}}
\expandafter\def\csname GW230914_111401_PYCBCPNSBH\endcsname{\reviewed{\ensuremath{<0.01}}}
\expandafter\def\csname GW230919_215712_PYCBCPNSBH\endcsname{\reviewed{\ensuremath{<0.01}}}
\expandafter\def\csname GW230920_064709_PYCBCPNSBH\endcsname{\reviewed{0.63}}
\expandafter\def\csname GW230920_071124_PYCBCPNSBH\endcsname{\reviewed{\ensuremath{<0.01}}}
\expandafter\def\csname GW230922_020344_PYCBCPNSBH\endcsname{\reviewed{\ensuremath{<0.01}}}
\expandafter\def\csname GW230922_040658_PYCBCPNSBH\endcsname{\reviewed{\ensuremath{<0.01}}}
\expandafter\def\csname GW230924_124453_PYCBCPNSBH\endcsname{\reviewed{\ensuremath{<0.01}}}
\expandafter\def\csname GW230925_143957_PYCBCPNSBH\endcsname{\reviewed{\text{--}}}
\expandafter\def\csname GW230927_043729_PYCBCPNSBH\endcsname{\reviewed{\ensuremath{<0.01}}}
\expandafter\def\csname GW230927_153832_PYCBCPNSBH\endcsname{\reviewed{\ensuremath{<0.01}}}
\expandafter\def\csname GW230928_215827_PYCBCPNSBH\endcsname{\reviewed{\ensuremath{<0.01}}}
\expandafter\def\csname GW230930_110730_PYCBCPNSBH\endcsname{\reviewed{\ensuremath{<0.01}}}
\expandafter\def\csname GW231001_140220_PYCBCPNSBH\endcsname{\reviewed{\ensuremath{<0.01}}}
\expandafter\def\csname GW231002_143916_PYCBCPNSBH\endcsname{\reviewed{\ensuremath{<0.01}}}
\expandafter\def\csname GW231004_232346_PYCBCPNSBH\endcsname{\reviewed{\text{--}}}
\expandafter\def\csname GW231005_021030_PYCBCPNSBH\endcsname{\reviewed{\ensuremath{<0.01}}}
\expandafter\def\csname GW231005_091549_PYCBCPNSBH\endcsname{\reviewed{\ensuremath{<0.01}}}
\expandafter\def\csname GW231005_144455_PYCBCPNSBH\endcsname{\reviewed{\ensuremath{<0.01}}}
\expandafter\def\csname GW231007_134720_PYCBCPNSBH\endcsname{\reviewed{\text{--}}}
\expandafter\def\csname GW231008_142521_PYCBCPNSBH\endcsname{\reviewed{\ensuremath{<0.01}}}
\expandafter\def\csname GW231013_135504_PYCBCPNSBH\endcsname{\reviewed{0.43}}
\expandafter\def\csname GW231014_040532_PYCBCPNSBH\endcsname{\reviewed{\ensuremath{<0.01}}}
\expandafter\def\csname GW231018_233037_PYCBCPNSBH\endcsname{\reviewed{0.05}}
\expandafter\def\csname GW231020_142947_PYCBCPNSBH\endcsname{\reviewed{0.10}}
\expandafter\def\csname GW231024_023603_PYCBCPNSBH\endcsname{\reviewed{\text{--}}}
\expandafter\def\csname GW231025_142306_PYCBCPNSBH\endcsname{\reviewed{\text{--}}}
\expandafter\def\csname GW231026_130704_PYCBCPNSBH\endcsname{\reviewed{\ensuremath{<0.01}}}
\expandafter\def\csname GW231028_153006_PYCBCPNSBH\endcsname{\reviewed{\ensuremath{<0.01}}}
\expandafter\def\csname GW231029_111508_PYCBCPNSBH\endcsname{\reviewed{\text{--}}}
\expandafter\def\csname GW231102_052214_PYCBCPNSBH\endcsname{\reviewed{\text{--}}}
\expandafter\def\csname GW231102_071736_PYCBCPNSBH\endcsname{\reviewed{0.22}}
\expandafter\def\csname GW231102_232433_PYCBCPNSBH\endcsname{\reviewed{\text{--}}}
\expandafter\def\csname GW231104_133418_PYCBCPNSBH\endcsname{\reviewed{\ensuremath{<0.01}}}
\expandafter\def\csname GW231108_125142_PYCBCPNSBH\endcsname{\reviewed{\ensuremath{<0.01}}}
\expandafter\def\csname GW231110_040320_PYCBCPNSBH\endcsname{\reviewed{\ensuremath{<0.01}}}
\expandafter\def\csname GW231113_062050_PYCBCPNSBH\endcsname{\reviewed{\ensuremath{<0.01}}}
\expandafter\def\csname GW231113_112825_PYCBCPNSBH\endcsname{\reviewed{\text{--}}}
\expandafter\def\csname GW231113_122623_PYCBCPNSBH\endcsname{\reviewed{\ensuremath{<0.01}}}
\expandafter\def\csname GW231113_150041_PYCBCPNSBH\endcsname{\reviewed{\ensuremath{<0.01}}}
\expandafter\def\csname GW231113_200417_PYCBCPNSBH\endcsname{\reviewed{0.17}}
\expandafter\def\csname GW231114_043211_PYCBCPNSBH\endcsname{\reviewed{\ensuremath{<0.01}}}
\expandafter\def\csname GW231118_005626_PYCBCPNSBH\endcsname{\reviewed{\ensuremath{<0.01}}}
\expandafter\def\csname GW231118_071402_PYCBCPNSBH\endcsname{\reviewed{\ensuremath{<0.01}}}
\expandafter\def\csname GW231118_090602_PYCBCPNSBH\endcsname{\reviewed{0.08}}
\expandafter\def\csname GW231119_075248_PYCBCPNSBH\endcsname{\reviewed{\ensuremath{<0.01}}}
\expandafter\def\csname GW231120_022103_PYCBCPNSBH\endcsname{\reviewed{0.27}}
\expandafter\def\csname GW231123_135430_PYCBCPNSBH\endcsname{\reviewed{\ensuremath{<0.01}}}
\expandafter\def\csname GW231126_010928_PYCBCPNSBH\endcsname{\reviewed{\ensuremath{<0.01}}}
\expandafter\def\csname GW231127_061546_PYCBCPNSBH\endcsname{\reviewed{\ensuremath{<0.01}}}
\expandafter\def\csname GW231127_165300_PYCBCPNSBH\endcsname{\reviewed{\ensuremath{<0.01}}}
\expandafter\def\csname GW231129_081745_PYCBCPNSBH\endcsname{\reviewed{\ensuremath{<0.01}}}
\expandafter\def\csname GW231204_090648_PYCBCPNSBH\endcsname{\reviewed{\text{--}}}
\expandafter\def\csname GW231206_010629_PYCBCPNSBH\endcsname{\reviewed{\ensuremath{<0.01}}}
\expandafter\def\csname GW231206_233134_PYCBCPNSBH\endcsname{\reviewed{\ensuremath{<0.01}}}
\expandafter\def\csname GW231206_233901_PYCBCPNSBH\endcsname{\reviewed{\ensuremath{<0.01}}}
\expandafter\def\csname GW231213_111417_PYCBCPNSBH\endcsname{\reviewed{\ensuremath{<0.01}}}
\expandafter\def\csname GW231220_173406_PYCBCPNSBH\endcsname{\reviewed{\ensuremath{<0.01}}}
\expandafter\def\csname GW231221_135041_PYCBCPNSBH\endcsname{\reviewed{\ensuremath{<0.01}}}
\expandafter\def\csname GW231223_032836_PYCBCPNSBH\endcsname{\reviewed{\ensuremath{<0.01}}}
\expandafter\def\csname GW231223_075055_PYCBCPNSBH\endcsname{\reviewed{0.27}}
\expandafter\def\csname GW231223_202619_PYCBCPNSBH\endcsname{\reviewed{0.09}}
\expandafter\def\csname GW231224_024321_PYCBCPNSBH\endcsname{\reviewed{0.30}}
\expandafter\def\csname GW231226_101520_PYCBCPNSBH\endcsname{\reviewed{\ensuremath{<0.01}}}
\expandafter\def\csname GW231230_170116_PYCBCPNSBH\endcsname{\reviewed{\text{--}}}
\expandafter\def\csname GW231231_120147_PYCBCPNSBH\endcsname{\reviewed{\ensuremath{<0.01}}}
\expandafter\def\csname GW231231_154016_PYCBCPNSBH\endcsname{\reviewed{\ensuremath{<0.01}}}
\expandafter\def\csname GW240104_164932_PYCBCPNSBH\endcsname{\reviewed{\ensuremath{<0.01}}}
\expandafter\def\csname GW240105_151143_PYCBCPNSBH\endcsname{\reviewed{0.39}}
\expandafter\def\csname GW240107_013215_PYCBCPNSBH\endcsname{\reviewed{\ensuremath{<0.01}}}
\expandafter\def\csname GW240109_050431_PYCBCPNSBH\endcsname{\reviewed{\ensuremath{<0.01}}}

\expandafter\def\csname GW230712_090405_UNIQUECWBEVENTS\endcsname{\reviewed{}}
\expandafter\def\csname GW230723_084820_UNIQUECWBEVENTS\endcsname{\reviewed{}}
\expandafter\def\csname GW230824_135331_UNIQUECWBEVENTS\endcsname{\reviewed{}}
\expandafter\def\csname GW231230_170116_UNIQUECWBEVENTS\endcsname{\reviewed{}}

\expandafter\def\csname GW230517_044807_UNIQUEGSTLALEVENTS\endcsname{\reviewed{}}
\expandafter\def\csname GW230528_145129_UNIQUEGSTLALEVENTS\endcsname{\reviewed{}}
\expandafter\def\csname GW230606_065320_UNIQUEGSTLALEVENTS\endcsname{\reviewed{}}
\expandafter\def\csname GW230610_061439_UNIQUEGSTLALEVENTS\endcsname{\reviewed{}}
\expandafter\def\csname GW230615_160825_UNIQUEGSTLALEVENTS\endcsname{\reviewed{}}
\expandafter\def\csname GW230630_070659_UNIQUEGSTLALEVENTS\endcsname{\reviewed{}}
\expandafter\def\csname GW230728_083628_UNIQUEGSTLALEVENTS\endcsname{\reviewed{}}
\expandafter\def\csname GW230807_205045_UNIQUEGSTLALEVENTS\endcsname{\reviewed{}}
\expandafter\def\csname GW230830_064744_UNIQUEGSTLALEVENTS\endcsname{\reviewed{}}
\expandafter\def\csname GW230902_150325_UNIQUEGSTLALEVENTS\endcsname{\reviewed{}}
\expandafter\def\csname GW231007_134720_UNIQUEGSTLALEVENTS\endcsname{\reviewed{}}
\expandafter\def\csname GW231024_023603_UNIQUEGSTLALEVENTS\endcsname{\reviewed{}}
\expandafter\def\csname GW231025_142306_UNIQUEGSTLALEVENTS\endcsname{\reviewed{}}
\expandafter\def\csname GW231029_111508_UNIQUEGSTLALEVENTS\endcsname{\reviewed{}}
\expandafter\def\csname GW231113_062050_UNIQUEGSTLALEVENTS\endcsname{\reviewed{}}
\expandafter\def\csname GW231113_112825_UNIQUEGSTLALEVENTS\endcsname{\reviewed{}}
\expandafter\def\csname GW231127_061546_UNIQUEGSTLALEVENTS\endcsname{\reviewed{}}
\expandafter\def\csname GW231204_090648_UNIQUEGSTLALEVENTS\endcsname{\reviewed{}}

\expandafter\def\csname GW230702_162025_UNIQUEMBTAEVENTS\endcsname{\reviewed{}}
\expandafter\def\csname GW230721_222634_UNIQUEMBTAEVENTS\endcsname{\reviewed{}}
\expandafter\def\csname GW230823_142524_UNIQUEMBTAEVENTS\endcsname{\reviewed{}}
\expandafter\def\csname GW230902_122814_UNIQUEMBTAEVENTS\endcsname{\reviewed{}}
\expandafter\def\csname GW230925_143957_UNIQUEMBTAEVENTS\endcsname{\reviewed{}}
\expandafter\def\csname GW231002_143916_UNIQUEMBTAEVENTS\endcsname{\reviewed{}}
\expandafter\def\csname GW231018_233037_UNIQUEMBTAEVENTS\endcsname{\reviewed{}}
\expandafter\def\csname GW231102_052214_UNIQUEMBTAEVENTS\endcsname{\reviewed{}}
\expandafter\def\csname GW231102_232433_UNIQUEMBTAEVENTS\endcsname{\reviewed{}}
\expandafter\def\csname GW231206_010629_UNIQUEMBTAEVENTS\endcsname{\reviewed{}}

\expandafter\def\csname GW230531_141100_UNIQUEPYCBCEVENTS\endcsname{\reviewed{}}
\expandafter\def\csname GW230603_174756_UNIQUEPYCBCEVENTS\endcsname{\reviewed{}}
\expandafter\def\csname GW230606_024545_UNIQUEPYCBCEVENTS\endcsname{\reviewed{}}
\expandafter\def\csname GW230618_102550_UNIQUEPYCBCEVENTS\endcsname{\reviewed{}}
\expandafter\def\csname GW230624_214944_UNIQUEPYCBCEVENTS\endcsname{\reviewed{}}
\expandafter\def\csname GW230625_211655_UNIQUEPYCBCEVENTS\endcsname{\reviewed{}}
\expandafter\def\csname GW230709_063445_UNIQUEPYCBCEVENTS\endcsname{\reviewed{}}
\expandafter\def\csname GW230717_102139_UNIQUEPYCBCEVENTS\endcsname{\reviewed{}}
\expandafter\def\csname GW230817_212349_UNIQUEPYCBCEVENTS\endcsname{\reviewed{}}
\expandafter\def\csname GW230831_134621_UNIQUEPYCBCEVENTS\endcsname{\reviewed{}}
\expandafter\def\csname GW230902_172430_UNIQUEPYCBCEVENTS\endcsname{\reviewed{}}
\expandafter\def\csname GW230902_224555_UNIQUEPYCBCEVENTS\endcsname{\reviewed{}}
\expandafter\def\csname GW230904_152545_UNIQUEPYCBCEVENTS\endcsname{\reviewed{}}
\expandafter\def\csname GW230920_064709_UNIQUEPYCBCEVENTS\endcsname{\reviewed{}}
\expandafter\def\csname GW231005_144455_UNIQUEPYCBCEVENTS\endcsname{\reviewed{}}
\expandafter\def\csname GW231013_135504_UNIQUEPYCBCEVENTS\endcsname{\reviewed{}}
\expandafter\def\csname GW231220_173406_UNIQUEPYCBCEVENTS\endcsname{\reviewed{}}
\expandafter\def\csname GW240105_151143_UNIQUEPYCBCEVENTS\endcsname{\reviewed{}}

\expandafter\def\csname GW230517_044807_CWBMASSONE\endcsname{\reviewed{\text{--}}}
\expandafter\def\csname GW230518_125908_CWBMASSONE\endcsname{\reviewed{\text{--}}}
\expandafter\def\csname GW230528_145129_CWBMASSONE\endcsname{\reviewed{\text{--}}}
\expandafter\def\csname GW230529_181500_CWBMASSONE\endcsname{\reviewed{\text{--}}}
\expandafter\def\csname GW230531_141100_CWBMASSONE\endcsname{\reviewed{\text{--}}}
\expandafter\def\csname GW230601_224134_CWBMASSONE\endcsname{\reviewed{\text{--}}}
\expandafter\def\csname GW230603_174756_CWBMASSONE\endcsname{\reviewed{\text{--}}}
\expandafter\def\csname GW230605_065343_CWBMASSONE\endcsname{\reviewed{\text{--}}}
\expandafter\def\csname GW230606_004305_CWBMASSONE\endcsname{\reviewed{\text{--}}}
\expandafter\def\csname GW230606_024545_CWBMASSONE\endcsname{\reviewed{\text{--}}}
\expandafter\def\csname GW230606_065320_CWBMASSONE\endcsname{\reviewed{\text{--}}}
\expandafter\def\csname GW230608_205047_CWBMASSONE\endcsname{\reviewed{\text{--}}}
\expandafter\def\csname GW230609_010824_CWBMASSONE\endcsname{\reviewed{\text{--}}}
\expandafter\def\csname GW230609_064958_CWBMASSONE\endcsname{\reviewed{\text{--}}}
\expandafter\def\csname GW230610_061439_CWBMASSONE\endcsname{\reviewed{\text{--}}}
\expandafter\def\csname GW230615_160825_CWBMASSONE\endcsname{\reviewed{\text{--}}}
\expandafter\def\csname GW230618_102550_CWBMASSONE\endcsname{\reviewed{\text{--}}}
\expandafter\def\csname GW230624_113103_CWBMASSONE\endcsname{\reviewed{\text{--}}}
\expandafter\def\csname GW230624_214944_CWBMASSONE\endcsname{\reviewed{\text{--}}}
\expandafter\def\csname GW230625_211655_CWBMASSONE\endcsname{\reviewed{\text{--}}}
\expandafter\def\csname GW230627_015337_CWBMASSONE\endcsname{\reviewed{\text{--}}}
\expandafter\def\csname GW230628_231200_CWBMASSONE\endcsname{\reviewed{\text{--}}}
\expandafter\def\csname GW230630_070659_CWBMASSONE\endcsname{\reviewed{\text{--}}}
\expandafter\def\csname GW230630_125806_CWBMASSONE\endcsname{\reviewed{\text{--}}}
\expandafter\def\csname GW230630_234532_CWBMASSONE\endcsname{\reviewed{\text{--}}}
\expandafter\def\csname GW230702_162025_CWBMASSONE\endcsname{\reviewed{\text{--}}}
\expandafter\def\csname GW230702_185453_CWBMASSONE\endcsname{\reviewed{\text{--}}}
\expandafter\def\csname GW230704_021211_CWBMASSONE\endcsname{\reviewed{\text{--}}}
\expandafter\def\csname GW230704_212616_CWBMASSONE\endcsname{\reviewed{\text{--}}}
\expandafter\def\csname GW230706_104333_CWBMASSONE\endcsname{\reviewed{\text{--}}}
\expandafter\def\csname GW230707_124047_CWBMASSONE\endcsname{\reviewed{\text{--}}}
\expandafter\def\csname GW230708_053705_CWBMASSONE\endcsname{\reviewed{\text{--}}}
\expandafter\def\csname GW230708_071859_CWBMASSONE\endcsname{\reviewed{\text{--}}}
\expandafter\def\csname GW230708_230935_CWBMASSONE\endcsname{\reviewed{\text{--}}}
\expandafter\def\csname GW230709_063445_CWBMASSONE\endcsname{\reviewed{\text{--}}}
\expandafter\def\csname GW230709_122727_CWBMASSONE\endcsname{\reviewed{\text{--}}}
\expandafter\def\csname GW230712_090405_CWBMASSONE\endcsname{\reviewed{\text{--}}}
\expandafter\def\csname GW230717_102139_CWBMASSONE\endcsname{\reviewed{\text{--}}}
\expandafter\def\csname GW230721_222634_CWBMASSONE\endcsname{\reviewed{\text{--}}}
\expandafter\def\csname GW230723_084820_CWBMASSONE\endcsname{\reviewed{\text{--}}}
\expandafter\def\csname GW230723_101834_CWBMASSONE\endcsname{\reviewed{\text{--}}}
\expandafter\def\csname GW230726_002940_CWBMASSONE\endcsname{\reviewed{\text{--}}}
\expandafter\def\csname GW230728_083628_CWBMASSONE\endcsname{\reviewed{\text{--}}}
\expandafter\def\csname GW230729_082317_CWBMASSONE\endcsname{\reviewed{\text{--}}}
\expandafter\def\csname GW230731_215307_CWBMASSONE\endcsname{\reviewed{\text{--}}}
\expandafter\def\csname GW230803_033412_CWBMASSONE\endcsname{\reviewed{\text{--}}}
\expandafter\def\csname GW230805_034249_CWBMASSONE\endcsname{\reviewed{\text{--}}}
\expandafter\def\csname GW230806_204041_CWBMASSONE\endcsname{\reviewed{\text{--}}}
\expandafter\def\csname GW230807_205045_CWBMASSONE\endcsname{\reviewed{\text{--}}}
\expandafter\def\csname GW230811_032116_CWBMASSONE\endcsname{\reviewed{\text{--}}}
\expandafter\def\csname GW230814_061920_CWBMASSONE\endcsname{\reviewed{\text{--}}}
\expandafter\def\csname GW230814_230901_CWBMASSONE\endcsname{\reviewed{\text{--}}}
\expandafter\def\csname GW230817_212349_CWBMASSONE\endcsname{\reviewed{\text{--}}}
\expandafter\def\csname GW230819_171910_CWBMASSONE\endcsname{\reviewed{\text{--}}}
\expandafter\def\csname GW230820_212515_CWBMASSONE\endcsname{\reviewed{\text{--}}}
\expandafter\def\csname GW230822_230337_CWBMASSONE\endcsname{\reviewed{\text{--}}}
\expandafter\def\csname GW230823_142524_CWBMASSONE\endcsname{\reviewed{\text{--}}}
\expandafter\def\csname GW230824_033047_CWBMASSONE\endcsname{\reviewed{\text{--}}}
\expandafter\def\csname GW230824_135331_CWBMASSONE\endcsname{\reviewed{\text{--}}}
\expandafter\def\csname GW230825_041334_CWBMASSONE\endcsname{\reviewed{\text{--}}}
\expandafter\def\csname GW230830_064744_CWBMASSONE\endcsname{\reviewed{\text{--}}}
\expandafter\def\csname GW230831_015414_CWBMASSONE\endcsname{\reviewed{\text{--}}}
\expandafter\def\csname GW230831_134621_CWBMASSONE\endcsname{\reviewed{\text{--}}}
\expandafter\def\csname GW230902_122814_CWBMASSONE\endcsname{\reviewed{\text{--}}}
\expandafter\def\csname GW230902_150325_CWBMASSONE\endcsname{\reviewed{\text{--}}}
\expandafter\def\csname GW230902_172430_CWBMASSONE\endcsname{\reviewed{\text{--}}}
\expandafter\def\csname GW230902_224555_CWBMASSONE\endcsname{\reviewed{\text{--}}}
\expandafter\def\csname GW230904_051013_CWBMASSONE\endcsname{\reviewed{\text{--}}}
\expandafter\def\csname GW230904_152545_CWBMASSONE\endcsname{\reviewed{\text{--}}}
\expandafter\def\csname GW230911_195324_CWBMASSONE\endcsname{\reviewed{\text{--}}}
\expandafter\def\csname GW230914_111401_CWBMASSONE\endcsname{\reviewed{\text{--}}}
\expandafter\def\csname GW230919_215712_CWBMASSONE\endcsname{\reviewed{\text{--}}}
\expandafter\def\csname GW230920_064709_CWBMASSONE\endcsname{\reviewed{\text{--}}}
\expandafter\def\csname GW230920_071124_CWBMASSONE\endcsname{\reviewed{\text{--}}}
\expandafter\def\csname GW230922_020344_CWBMASSONE\endcsname{\reviewed{\text{--}}}
\expandafter\def\csname GW230922_040658_CWBMASSONE\endcsname{\reviewed{\text{--}}}
\expandafter\def\csname GW230924_124453_CWBMASSONE\endcsname{\reviewed{\text{--}}}
\expandafter\def\csname GW230925_143957_CWBMASSONE\endcsname{\reviewed{\text{--}}}
\expandafter\def\csname GW230927_043729_CWBMASSONE\endcsname{\reviewed{\text{--}}}
\expandafter\def\csname GW230927_153832_CWBMASSONE\endcsname{\reviewed{\text{--}}}
\expandafter\def\csname GW230928_215827_CWBMASSONE\endcsname{\reviewed{\text{--}}}
\expandafter\def\csname GW230930_110730_CWBMASSONE\endcsname{\reviewed{\text{--}}}
\expandafter\def\csname GW231001_140220_CWBMASSONE\endcsname{\reviewed{\text{--}}}
\expandafter\def\csname GW231002_143916_CWBMASSONE\endcsname{\reviewed{\text{--}}}
\expandafter\def\csname GW231004_232346_CWBMASSONE\endcsname{\reviewed{\text{--}}}
\expandafter\def\csname GW231005_021030_CWBMASSONE\endcsname{\reviewed{\text{--}}}
\expandafter\def\csname GW231005_091549_CWBMASSONE\endcsname{\reviewed{\text{--}}}
\expandafter\def\csname GW231005_144455_CWBMASSONE\endcsname{\reviewed{\text{--}}}
\expandafter\def\csname GW231007_134720_CWBMASSONE\endcsname{\reviewed{\text{--}}}
\expandafter\def\csname GW231008_142521_CWBMASSONE\endcsname{\reviewed{\text{--}}}
\expandafter\def\csname GW231013_135504_CWBMASSONE\endcsname{\reviewed{\text{--}}}
\expandafter\def\csname GW231014_040532_CWBMASSONE\endcsname{\reviewed{\text{--}}}
\expandafter\def\csname GW231018_233037_CWBMASSONE\endcsname{\reviewed{\text{--}}}
\expandafter\def\csname GW231020_142947_CWBMASSONE\endcsname{\reviewed{\text{--}}}
\expandafter\def\csname GW231024_023603_CWBMASSONE\endcsname{\reviewed{\text{--}}}
\expandafter\def\csname GW231025_142306_CWBMASSONE\endcsname{\reviewed{\text{--}}}
\expandafter\def\csname GW231026_130704_CWBMASSONE\endcsname{\reviewed{\text{--}}}
\expandafter\def\csname GW231028_153006_CWBMASSONE\endcsname{\reviewed{\text{--}}}
\expandafter\def\csname GW231029_111508_CWBMASSONE\endcsname{\reviewed{\text{--}}}
\expandafter\def\csname GW231102_052214_CWBMASSONE\endcsname{\reviewed{\text{--}}}
\expandafter\def\csname GW231102_071736_CWBMASSONE\endcsname{\reviewed{\text{--}}}
\expandafter\def\csname GW231102_232433_CWBMASSONE\endcsname{\reviewed{\text{--}}}
\expandafter\def\csname GW231104_133418_CWBMASSONE\endcsname{\reviewed{\text{--}}}
\expandafter\def\csname GW231108_125142_CWBMASSONE\endcsname{\reviewed{\text{--}}}
\expandafter\def\csname GW231110_040320_CWBMASSONE\endcsname{\reviewed{\text{--}}}
\expandafter\def\csname GW231113_062050_CWBMASSONE\endcsname{\reviewed{\text{--}}}
\expandafter\def\csname GW231113_112825_CWBMASSONE\endcsname{\reviewed{\text{--}}}
\expandafter\def\csname GW231113_122623_CWBMASSONE\endcsname{\reviewed{\text{--}}}
\expandafter\def\csname GW231113_150041_CWBMASSONE\endcsname{\reviewed{\text{--}}}
\expandafter\def\csname GW231113_200417_CWBMASSONE\endcsname{\reviewed{\text{--}}}
\expandafter\def\csname GW231114_043211_CWBMASSONE\endcsname{\reviewed{\text{--}}}
\expandafter\def\csname GW231118_005626_CWBMASSONE\endcsname{\reviewed{\text{--}}}
\expandafter\def\csname GW231118_071402_CWBMASSONE\endcsname{\reviewed{\text{--}}}
\expandafter\def\csname GW231118_090602_CWBMASSONE\endcsname{\reviewed{\text{--}}}
\expandafter\def\csname GW231119_075248_CWBMASSONE\endcsname{\reviewed{\text{--}}}
\expandafter\def\csname GW231120_022103_CWBMASSONE\endcsname{\reviewed{\text{--}}}
\expandafter\def\csname GW231123_135430_CWBMASSONE\endcsname{\reviewed{\text{--}}}
\expandafter\def\csname GW231126_010928_CWBMASSONE\endcsname{\reviewed{\text{--}}}
\expandafter\def\csname GW231127_061546_CWBMASSONE\endcsname{\reviewed{\text{--}}}
\expandafter\def\csname GW231127_165300_CWBMASSONE\endcsname{\reviewed{\text{--}}}
\expandafter\def\csname GW231129_081745_CWBMASSONE\endcsname{\reviewed{\text{--}}}
\expandafter\def\csname GW231204_090648_CWBMASSONE\endcsname{\reviewed{\text{--}}}
\expandafter\def\csname GW231206_010629_CWBMASSONE\endcsname{\reviewed{\text{--}}}
\expandafter\def\csname GW231206_233134_CWBMASSONE\endcsname{\reviewed{\text{--}}}
\expandafter\def\csname GW231206_233901_CWBMASSONE\endcsname{\reviewed{\text{--}}}
\expandafter\def\csname GW231213_111417_CWBMASSONE\endcsname{\reviewed{\text{--}}}
\expandafter\def\csname GW231220_173406_CWBMASSONE\endcsname{\reviewed{\text{--}}}
\expandafter\def\csname GW231221_135041_CWBMASSONE\endcsname{\reviewed{\text{--}}}
\expandafter\def\csname GW231223_032836_CWBMASSONE\endcsname{\reviewed{\text{--}}}
\expandafter\def\csname GW231223_075055_CWBMASSONE\endcsname{\reviewed{\text{--}}}
\expandafter\def\csname GW231223_202619_CWBMASSONE\endcsname{\reviewed{\text{--}}}
\expandafter\def\csname GW231224_024321_CWBMASSONE\endcsname{\reviewed{\text{--}}}
\expandafter\def\csname GW231226_101520_CWBMASSONE\endcsname{\reviewed{\text{--}}}
\expandafter\def\csname GW231230_170116_CWBMASSONE\endcsname{\reviewed{\text{--}}}
\expandafter\def\csname GW231231_120147_CWBMASSONE\endcsname{\reviewed{\text{--}}}
\expandafter\def\csname GW231231_154016_CWBMASSONE\endcsname{\reviewed{\text{--}}}
\expandafter\def\csname GW240104_164932_CWBMASSONE\endcsname{\reviewed{\text{--}}}
\expandafter\def\csname GW240105_151143_CWBMASSONE\endcsname{\reviewed{\text{--}}}
\expandafter\def\csname GW240107_013215_CWBMASSONE\endcsname{\reviewed{\text{--}}}
\expandafter\def\csname GW240109_050431_CWBMASSONE\endcsname{\reviewed{\text{--}}}

\expandafter\def\csname GW230517_044807_CWBMASSTWO\endcsname{\reviewed{\text{--}}}
\expandafter\def\csname GW230518_125908_CWBMASSTWO\endcsname{\reviewed{\text{--}}}
\expandafter\def\csname GW230528_145129_CWBMASSTWO\endcsname{\reviewed{\text{--}}}
\expandafter\def\csname GW230529_181500_CWBMASSTWO\endcsname{\reviewed{\text{--}}}
\expandafter\def\csname GW230531_141100_CWBMASSTWO\endcsname{\reviewed{\text{--}}}
\expandafter\def\csname GW230601_224134_CWBMASSTWO\endcsname{\reviewed{\text{--}}}
\expandafter\def\csname GW230603_174756_CWBMASSTWO\endcsname{\reviewed{\text{--}}}
\expandafter\def\csname GW230605_065343_CWBMASSTWO\endcsname{\reviewed{\text{--}}}
\expandafter\def\csname GW230606_004305_CWBMASSTWO\endcsname{\reviewed{\text{--}}}
\expandafter\def\csname GW230606_024545_CWBMASSTWO\endcsname{\reviewed{\text{--}}}
\expandafter\def\csname GW230606_065320_CWBMASSTWO\endcsname{\reviewed{\text{--}}}
\expandafter\def\csname GW230608_205047_CWBMASSTWO\endcsname{\reviewed{\text{--}}}
\expandafter\def\csname GW230609_010824_CWBMASSTWO\endcsname{\reviewed{\text{--}}}
\expandafter\def\csname GW230609_064958_CWBMASSTWO\endcsname{\reviewed{\text{--}}}
\expandafter\def\csname GW230610_061439_CWBMASSTWO\endcsname{\reviewed{\text{--}}}
\expandafter\def\csname GW230615_160825_CWBMASSTWO\endcsname{\reviewed{\text{--}}}
\expandafter\def\csname GW230618_102550_CWBMASSTWO\endcsname{\reviewed{\text{--}}}
\expandafter\def\csname GW230624_113103_CWBMASSTWO\endcsname{\reviewed{\text{--}}}
\expandafter\def\csname GW230624_214944_CWBMASSTWO\endcsname{\reviewed{\text{--}}}
\expandafter\def\csname GW230625_211655_CWBMASSTWO\endcsname{\reviewed{\text{--}}}
\expandafter\def\csname GW230627_015337_CWBMASSTWO\endcsname{\reviewed{\text{--}}}
\expandafter\def\csname GW230628_231200_CWBMASSTWO\endcsname{\reviewed{\text{--}}}
\expandafter\def\csname GW230630_070659_CWBMASSTWO\endcsname{\reviewed{\text{--}}}
\expandafter\def\csname GW230630_125806_CWBMASSTWO\endcsname{\reviewed{\text{--}}}
\expandafter\def\csname GW230630_234532_CWBMASSTWO\endcsname{\reviewed{\text{--}}}
\expandafter\def\csname GW230702_162025_CWBMASSTWO\endcsname{\reviewed{\text{--}}}
\expandafter\def\csname GW230702_185453_CWBMASSTWO\endcsname{\reviewed{\text{--}}}
\expandafter\def\csname GW230704_021211_CWBMASSTWO\endcsname{\reviewed{\text{--}}}
\expandafter\def\csname GW230704_212616_CWBMASSTWO\endcsname{\reviewed{\text{--}}}
\expandafter\def\csname GW230706_104333_CWBMASSTWO\endcsname{\reviewed{\text{--}}}
\expandafter\def\csname GW230707_124047_CWBMASSTWO\endcsname{\reviewed{\text{--}}}
\expandafter\def\csname GW230708_053705_CWBMASSTWO\endcsname{\reviewed{\text{--}}}
\expandafter\def\csname GW230708_071859_CWBMASSTWO\endcsname{\reviewed{\text{--}}}
\expandafter\def\csname GW230708_230935_CWBMASSTWO\endcsname{\reviewed{\text{--}}}
\expandafter\def\csname GW230709_063445_CWBMASSTWO\endcsname{\reviewed{\text{--}}}
\expandafter\def\csname GW230709_122727_CWBMASSTWO\endcsname{\reviewed{\text{--}}}
\expandafter\def\csname GW230712_090405_CWBMASSTWO\endcsname{\reviewed{\text{--}}}
\expandafter\def\csname GW230717_102139_CWBMASSTWO\endcsname{\reviewed{\text{--}}}
\expandafter\def\csname GW230721_222634_CWBMASSTWO\endcsname{\reviewed{\text{--}}}
\expandafter\def\csname GW230723_084820_CWBMASSTWO\endcsname{\reviewed{\text{--}}}
\expandafter\def\csname GW230723_101834_CWBMASSTWO\endcsname{\reviewed{\text{--}}}
\expandafter\def\csname GW230726_002940_CWBMASSTWO\endcsname{\reviewed{\text{--}}}
\expandafter\def\csname GW230728_083628_CWBMASSTWO\endcsname{\reviewed{\text{--}}}
\expandafter\def\csname GW230729_082317_CWBMASSTWO\endcsname{\reviewed{\text{--}}}
\expandafter\def\csname GW230731_215307_CWBMASSTWO\endcsname{\reviewed{\text{--}}}
\expandafter\def\csname GW230803_033412_CWBMASSTWO\endcsname{\reviewed{\text{--}}}
\expandafter\def\csname GW230805_034249_CWBMASSTWO\endcsname{\reviewed{\text{--}}}
\expandafter\def\csname GW230806_204041_CWBMASSTWO\endcsname{\reviewed{\text{--}}}
\expandafter\def\csname GW230807_205045_CWBMASSTWO\endcsname{\reviewed{\text{--}}}
\expandafter\def\csname GW230811_032116_CWBMASSTWO\endcsname{\reviewed{\text{--}}}
\expandafter\def\csname GW230814_061920_CWBMASSTWO\endcsname{\reviewed{\text{--}}}
\expandafter\def\csname GW230814_230901_CWBMASSTWO\endcsname{\reviewed{\text{--}}}
\expandafter\def\csname GW230817_212349_CWBMASSTWO\endcsname{\reviewed{\text{--}}}
\expandafter\def\csname GW230819_171910_CWBMASSTWO\endcsname{\reviewed{\text{--}}}
\expandafter\def\csname GW230820_212515_CWBMASSTWO\endcsname{\reviewed{\text{--}}}
\expandafter\def\csname GW230822_230337_CWBMASSTWO\endcsname{\reviewed{\text{--}}}
\expandafter\def\csname GW230823_142524_CWBMASSTWO\endcsname{\reviewed{\text{--}}}
\expandafter\def\csname GW230824_033047_CWBMASSTWO\endcsname{\reviewed{\text{--}}}
\expandafter\def\csname GW230824_135331_CWBMASSTWO\endcsname{\reviewed{\text{--}}}
\expandafter\def\csname GW230825_041334_CWBMASSTWO\endcsname{\reviewed{\text{--}}}
\expandafter\def\csname GW230830_064744_CWBMASSTWO\endcsname{\reviewed{\text{--}}}
\expandafter\def\csname GW230831_015414_CWBMASSTWO\endcsname{\reviewed{\text{--}}}
\expandafter\def\csname GW230831_134621_CWBMASSTWO\endcsname{\reviewed{\text{--}}}
\expandafter\def\csname GW230902_122814_CWBMASSTWO\endcsname{\reviewed{\text{--}}}
\expandafter\def\csname GW230902_150325_CWBMASSTWO\endcsname{\reviewed{\text{--}}}
\expandafter\def\csname GW230902_172430_CWBMASSTWO\endcsname{\reviewed{\text{--}}}
\expandafter\def\csname GW230902_224555_CWBMASSTWO\endcsname{\reviewed{\text{--}}}
\expandafter\def\csname GW230904_051013_CWBMASSTWO\endcsname{\reviewed{\text{--}}}
\expandafter\def\csname GW230904_152545_CWBMASSTWO\endcsname{\reviewed{\text{--}}}
\expandafter\def\csname GW230911_195324_CWBMASSTWO\endcsname{\reviewed{\text{--}}}
\expandafter\def\csname GW230914_111401_CWBMASSTWO\endcsname{\reviewed{\text{--}}}
\expandafter\def\csname GW230919_215712_CWBMASSTWO\endcsname{\reviewed{\text{--}}}
\expandafter\def\csname GW230920_064709_CWBMASSTWO\endcsname{\reviewed{\text{--}}}
\expandafter\def\csname GW230920_071124_CWBMASSTWO\endcsname{\reviewed{\text{--}}}
\expandafter\def\csname GW230922_020344_CWBMASSTWO\endcsname{\reviewed{\text{--}}}
\expandafter\def\csname GW230922_040658_CWBMASSTWO\endcsname{\reviewed{\text{--}}}
\expandafter\def\csname GW230924_124453_CWBMASSTWO\endcsname{\reviewed{\text{--}}}
\expandafter\def\csname GW230925_143957_CWBMASSTWO\endcsname{\reviewed{\text{--}}}
\expandafter\def\csname GW230927_043729_CWBMASSTWO\endcsname{\reviewed{\text{--}}}
\expandafter\def\csname GW230927_153832_CWBMASSTWO\endcsname{\reviewed{\text{--}}}
\expandafter\def\csname GW230928_215827_CWBMASSTWO\endcsname{\reviewed{\text{--}}}
\expandafter\def\csname GW230930_110730_CWBMASSTWO\endcsname{\reviewed{\text{--}}}
\expandafter\def\csname GW231001_140220_CWBMASSTWO\endcsname{\reviewed{\text{--}}}
\expandafter\def\csname GW231002_143916_CWBMASSTWO\endcsname{\reviewed{\text{--}}}
\expandafter\def\csname GW231004_232346_CWBMASSTWO\endcsname{\reviewed{\text{--}}}
\expandafter\def\csname GW231005_021030_CWBMASSTWO\endcsname{\reviewed{\text{--}}}
\expandafter\def\csname GW231005_091549_CWBMASSTWO\endcsname{\reviewed{\text{--}}}
\expandafter\def\csname GW231005_144455_CWBMASSTWO\endcsname{\reviewed{\text{--}}}
\expandafter\def\csname GW231007_134720_CWBMASSTWO\endcsname{\reviewed{\text{--}}}
\expandafter\def\csname GW231008_142521_CWBMASSTWO\endcsname{\reviewed{\text{--}}}
\expandafter\def\csname GW231013_135504_CWBMASSTWO\endcsname{\reviewed{\text{--}}}
\expandafter\def\csname GW231014_040532_CWBMASSTWO\endcsname{\reviewed{\text{--}}}
\expandafter\def\csname GW231018_233037_CWBMASSTWO\endcsname{\reviewed{\text{--}}}
\expandafter\def\csname GW231020_142947_CWBMASSTWO\endcsname{\reviewed{\text{--}}}
\expandafter\def\csname GW231024_023603_CWBMASSTWO\endcsname{\reviewed{\text{--}}}
\expandafter\def\csname GW231025_142306_CWBMASSTWO\endcsname{\reviewed{\text{--}}}
\expandafter\def\csname GW231026_130704_CWBMASSTWO\endcsname{\reviewed{\text{--}}}
\expandafter\def\csname GW231028_153006_CWBMASSTWO\endcsname{\reviewed{\text{--}}}
\expandafter\def\csname GW231029_111508_CWBMASSTWO\endcsname{\reviewed{\text{--}}}
\expandafter\def\csname GW231102_052214_CWBMASSTWO\endcsname{\reviewed{\text{--}}}
\expandafter\def\csname GW231102_071736_CWBMASSTWO\endcsname{\reviewed{\text{--}}}
\expandafter\def\csname GW231102_232433_CWBMASSTWO\endcsname{\reviewed{\text{--}}}
\expandafter\def\csname GW231104_133418_CWBMASSTWO\endcsname{\reviewed{\text{--}}}
\expandafter\def\csname GW231108_125142_CWBMASSTWO\endcsname{\reviewed{\text{--}}}
\expandafter\def\csname GW231110_040320_CWBMASSTWO\endcsname{\reviewed{\text{--}}}
\expandafter\def\csname GW231113_062050_CWBMASSTWO\endcsname{\reviewed{\text{--}}}
\expandafter\def\csname GW231113_112825_CWBMASSTWO\endcsname{\reviewed{\text{--}}}
\expandafter\def\csname GW231113_122623_CWBMASSTWO\endcsname{\reviewed{\text{--}}}
\expandafter\def\csname GW231113_150041_CWBMASSTWO\endcsname{\reviewed{\text{--}}}
\expandafter\def\csname GW231113_200417_CWBMASSTWO\endcsname{\reviewed{\text{--}}}
\expandafter\def\csname GW231114_043211_CWBMASSTWO\endcsname{\reviewed{\text{--}}}
\expandafter\def\csname GW231118_005626_CWBMASSTWO\endcsname{\reviewed{\text{--}}}
\expandafter\def\csname GW231118_071402_CWBMASSTWO\endcsname{\reviewed{\text{--}}}
\expandafter\def\csname GW231118_090602_CWBMASSTWO\endcsname{\reviewed{\text{--}}}
\expandafter\def\csname GW231119_075248_CWBMASSTWO\endcsname{\reviewed{\text{--}}}
\expandafter\def\csname GW231120_022103_CWBMASSTWO\endcsname{\reviewed{\text{--}}}
\expandafter\def\csname GW231123_135430_CWBMASSTWO\endcsname{\reviewed{\text{--}}}
\expandafter\def\csname GW231126_010928_CWBMASSTWO\endcsname{\reviewed{\text{--}}}
\expandafter\def\csname GW231127_061546_CWBMASSTWO\endcsname{\reviewed{\text{--}}}
\expandafter\def\csname GW231127_165300_CWBMASSTWO\endcsname{\reviewed{\text{--}}}
\expandafter\def\csname GW231129_081745_CWBMASSTWO\endcsname{\reviewed{\text{--}}}
\expandafter\def\csname GW231204_090648_CWBMASSTWO\endcsname{\reviewed{\text{--}}}
\expandafter\def\csname GW231206_010629_CWBMASSTWO\endcsname{\reviewed{\text{--}}}
\expandafter\def\csname GW231206_233134_CWBMASSTWO\endcsname{\reviewed{\text{--}}}
\expandafter\def\csname GW231206_233901_CWBMASSTWO\endcsname{\reviewed{\text{--}}}
\expandafter\def\csname GW231213_111417_CWBMASSTWO\endcsname{\reviewed{\text{--}}}
\expandafter\def\csname GW231220_173406_CWBMASSTWO\endcsname{\reviewed{\text{--}}}
\expandafter\def\csname GW231221_135041_CWBMASSTWO\endcsname{\reviewed{\text{--}}}
\expandafter\def\csname GW231223_032836_CWBMASSTWO\endcsname{\reviewed{\text{--}}}
\expandafter\def\csname GW231223_075055_CWBMASSTWO\endcsname{\reviewed{\text{--}}}
\expandafter\def\csname GW231223_202619_CWBMASSTWO\endcsname{\reviewed{\text{--}}}
\expandafter\def\csname GW231224_024321_CWBMASSTWO\endcsname{\reviewed{\text{--}}}
\expandafter\def\csname GW231226_101520_CWBMASSTWO\endcsname{\reviewed{\text{--}}}
\expandafter\def\csname GW231230_170116_CWBMASSTWO\endcsname{\reviewed{\text{--}}}
\expandafter\def\csname GW231231_120147_CWBMASSTWO\endcsname{\reviewed{\text{--}}}
\expandafter\def\csname GW231231_154016_CWBMASSTWO\endcsname{\reviewed{\text{--}}}
\expandafter\def\csname GW240104_164932_CWBMASSTWO\endcsname{\reviewed{\text{--}}}
\expandafter\def\csname GW240105_151143_CWBMASSTWO\endcsname{\reviewed{\text{--}}}
\expandafter\def\csname GW240107_013215_CWBMASSTWO\endcsname{\reviewed{\text{--}}}
\expandafter\def\csname GW240109_050431_CWBMASSTWO\endcsname{\reviewed{\text{--}}}

\expandafter\def\csname GW230517_044807_CWBMASSRATIO\endcsname{\reviewed{\text{--}}}
\expandafter\def\csname GW230518_125908_CWBMASSRATIO\endcsname{\reviewed{\text{--}}}
\expandafter\def\csname GW230528_145129_CWBMASSRATIO\endcsname{\reviewed{\text{--}}}
\expandafter\def\csname GW230529_181500_CWBMASSRATIO\endcsname{\reviewed{\text{--}}}
\expandafter\def\csname GW230531_141100_CWBMASSRATIO\endcsname{\reviewed{\text{--}}}
\expandafter\def\csname GW230601_224134_CWBMASSRATIO\endcsname{\reviewed{\text{--}}}
\expandafter\def\csname GW230603_174756_CWBMASSRATIO\endcsname{\reviewed{\text{--}}}
\expandafter\def\csname GW230605_065343_CWBMASSRATIO\endcsname{\reviewed{\text{--}}}
\expandafter\def\csname GW230606_004305_CWBMASSRATIO\endcsname{\reviewed{\text{--}}}
\expandafter\def\csname GW230606_024545_CWBMASSRATIO\endcsname{\reviewed{\text{--}}}
\expandafter\def\csname GW230606_065320_CWBMASSRATIO\endcsname{\reviewed{\text{--}}}
\expandafter\def\csname GW230608_205047_CWBMASSRATIO\endcsname{\reviewed{\text{--}}}
\expandafter\def\csname GW230609_010824_CWBMASSRATIO\endcsname{\reviewed{\text{--}}}
\expandafter\def\csname GW230609_064958_CWBMASSRATIO\endcsname{\reviewed{\text{--}}}
\expandafter\def\csname GW230610_061439_CWBMASSRATIO\endcsname{\reviewed{\text{--}}}
\expandafter\def\csname GW230615_160825_CWBMASSRATIO\endcsname{\reviewed{\text{--}}}
\expandafter\def\csname GW230618_102550_CWBMASSRATIO\endcsname{\reviewed{\text{--}}}
\expandafter\def\csname GW230624_113103_CWBMASSRATIO\endcsname{\reviewed{\text{--}}}
\expandafter\def\csname GW230624_214944_CWBMASSRATIO\endcsname{\reviewed{\text{--}}}
\expandafter\def\csname GW230625_211655_CWBMASSRATIO\endcsname{\reviewed{\text{--}}}
\expandafter\def\csname GW230627_015337_CWBMASSRATIO\endcsname{\reviewed{\text{--}}}
\expandafter\def\csname GW230628_231200_CWBMASSRATIO\endcsname{\reviewed{\text{--}}}
\expandafter\def\csname GW230630_070659_CWBMASSRATIO\endcsname{\reviewed{\text{--}}}
\expandafter\def\csname GW230630_125806_CWBMASSRATIO\endcsname{\reviewed{\text{--}}}
\expandafter\def\csname GW230630_234532_CWBMASSRATIO\endcsname{\reviewed{\text{--}}}
\expandafter\def\csname GW230702_162025_CWBMASSRATIO\endcsname{\reviewed{\text{--}}}
\expandafter\def\csname GW230702_185453_CWBMASSRATIO\endcsname{\reviewed{\text{--}}}
\expandafter\def\csname GW230704_021211_CWBMASSRATIO\endcsname{\reviewed{\text{--}}}
\expandafter\def\csname GW230704_212616_CWBMASSRATIO\endcsname{\reviewed{\text{--}}}
\expandafter\def\csname GW230706_104333_CWBMASSRATIO\endcsname{\reviewed{\text{--}}}
\expandafter\def\csname GW230707_124047_CWBMASSRATIO\endcsname{\reviewed{\text{--}}}
\expandafter\def\csname GW230708_053705_CWBMASSRATIO\endcsname{\reviewed{\text{--}}}
\expandafter\def\csname GW230708_071859_CWBMASSRATIO\endcsname{\reviewed{\text{--}}}
\expandafter\def\csname GW230708_230935_CWBMASSRATIO\endcsname{\reviewed{\text{--}}}
\expandafter\def\csname GW230709_063445_CWBMASSRATIO\endcsname{\reviewed{\text{--}}}
\expandafter\def\csname GW230709_122727_CWBMASSRATIO\endcsname{\reviewed{\text{--}}}
\expandafter\def\csname GW230712_090405_CWBMASSRATIO\endcsname{\reviewed{\text{--}}}
\expandafter\def\csname GW230717_102139_CWBMASSRATIO\endcsname{\reviewed{\text{--}}}
\expandafter\def\csname GW230721_222634_CWBMASSRATIO\endcsname{\reviewed{\text{--}}}
\expandafter\def\csname GW230723_084820_CWBMASSRATIO\endcsname{\reviewed{\text{--}}}
\expandafter\def\csname GW230723_101834_CWBMASSRATIO\endcsname{\reviewed{\text{--}}}
\expandafter\def\csname GW230726_002940_CWBMASSRATIO\endcsname{\reviewed{\text{--}}}
\expandafter\def\csname GW230728_083628_CWBMASSRATIO\endcsname{\reviewed{\text{--}}}
\expandafter\def\csname GW230729_082317_CWBMASSRATIO\endcsname{\reviewed{\text{--}}}
\expandafter\def\csname GW230731_215307_CWBMASSRATIO\endcsname{\reviewed{\text{--}}}
\expandafter\def\csname GW230803_033412_CWBMASSRATIO\endcsname{\reviewed{\text{--}}}
\expandafter\def\csname GW230805_034249_CWBMASSRATIO\endcsname{\reviewed{\text{--}}}
\expandafter\def\csname GW230806_204041_CWBMASSRATIO\endcsname{\reviewed{\text{--}}}
\expandafter\def\csname GW230807_205045_CWBMASSRATIO\endcsname{\reviewed{\text{--}}}
\expandafter\def\csname GW230811_032116_CWBMASSRATIO\endcsname{\reviewed{\text{--}}}
\expandafter\def\csname GW230814_061920_CWBMASSRATIO\endcsname{\reviewed{\text{--}}}
\expandafter\def\csname GW230814_230901_CWBMASSRATIO\endcsname{\reviewed{\text{--}}}
\expandafter\def\csname GW230817_212349_CWBMASSRATIO\endcsname{\reviewed{\text{--}}}
\expandafter\def\csname GW230819_171910_CWBMASSRATIO\endcsname{\reviewed{\text{--}}}
\expandafter\def\csname GW230820_212515_CWBMASSRATIO\endcsname{\reviewed{\text{--}}}
\expandafter\def\csname GW230822_230337_CWBMASSRATIO\endcsname{\reviewed{\text{--}}}
\expandafter\def\csname GW230823_142524_CWBMASSRATIO\endcsname{\reviewed{\text{--}}}
\expandafter\def\csname GW230824_033047_CWBMASSRATIO\endcsname{\reviewed{\text{--}}}
\expandafter\def\csname GW230824_135331_CWBMASSRATIO\endcsname{\reviewed{\text{--}}}
\expandafter\def\csname GW230825_041334_CWBMASSRATIO\endcsname{\reviewed{\text{--}}}
\expandafter\def\csname GW230830_064744_CWBMASSRATIO\endcsname{\reviewed{\text{--}}}
\expandafter\def\csname GW230831_015414_CWBMASSRATIO\endcsname{\reviewed{\text{--}}}
\expandafter\def\csname GW230831_134621_CWBMASSRATIO\endcsname{\reviewed{\text{--}}}
\expandafter\def\csname GW230902_122814_CWBMASSRATIO\endcsname{\reviewed{\text{--}}}
\expandafter\def\csname GW230902_150325_CWBMASSRATIO\endcsname{\reviewed{\text{--}}}
\expandafter\def\csname GW230902_172430_CWBMASSRATIO\endcsname{\reviewed{\text{--}}}
\expandafter\def\csname GW230902_224555_CWBMASSRATIO\endcsname{\reviewed{\text{--}}}
\expandafter\def\csname GW230904_051013_CWBMASSRATIO\endcsname{\reviewed{\text{--}}}
\expandafter\def\csname GW230904_152545_CWBMASSRATIO\endcsname{\reviewed{\text{--}}}
\expandafter\def\csname GW230911_195324_CWBMASSRATIO\endcsname{\reviewed{\text{--}}}
\expandafter\def\csname GW230914_111401_CWBMASSRATIO\endcsname{\reviewed{\text{--}}}
\expandafter\def\csname GW230919_215712_CWBMASSRATIO\endcsname{\reviewed{\text{--}}}
\expandafter\def\csname GW230920_064709_CWBMASSRATIO\endcsname{\reviewed{\text{--}}}
\expandafter\def\csname GW230920_071124_CWBMASSRATIO\endcsname{\reviewed{\text{--}}}
\expandafter\def\csname GW230922_020344_CWBMASSRATIO\endcsname{\reviewed{\text{--}}}
\expandafter\def\csname GW230922_040658_CWBMASSRATIO\endcsname{\reviewed{\text{--}}}
\expandafter\def\csname GW230924_124453_CWBMASSRATIO\endcsname{\reviewed{\text{--}}}
\expandafter\def\csname GW230925_143957_CWBMASSRATIO\endcsname{\reviewed{\text{--}}}
\expandafter\def\csname GW230927_043729_CWBMASSRATIO\endcsname{\reviewed{\text{--}}}
\expandafter\def\csname GW230927_153832_CWBMASSRATIO\endcsname{\reviewed{\text{--}}}
\expandafter\def\csname GW230928_215827_CWBMASSRATIO\endcsname{\reviewed{\text{--}}}
\expandafter\def\csname GW230930_110730_CWBMASSRATIO\endcsname{\reviewed{\text{--}}}
\expandafter\def\csname GW231001_140220_CWBMASSRATIO\endcsname{\reviewed{\text{--}}}
\expandafter\def\csname GW231002_143916_CWBMASSRATIO\endcsname{\reviewed{\text{--}}}
\expandafter\def\csname GW231004_232346_CWBMASSRATIO\endcsname{\reviewed{\text{--}}}
\expandafter\def\csname GW231005_021030_CWBMASSRATIO\endcsname{\reviewed{\text{--}}}
\expandafter\def\csname GW231005_091549_CWBMASSRATIO\endcsname{\reviewed{\text{--}}}
\expandafter\def\csname GW231005_144455_CWBMASSRATIO\endcsname{\reviewed{\text{--}}}
\expandafter\def\csname GW231007_134720_CWBMASSRATIO\endcsname{\reviewed{\text{--}}}
\expandafter\def\csname GW231008_142521_CWBMASSRATIO\endcsname{\reviewed{\text{--}}}
\expandafter\def\csname GW231013_135504_CWBMASSRATIO\endcsname{\reviewed{\text{--}}}
\expandafter\def\csname GW231014_040532_CWBMASSRATIO\endcsname{\reviewed{\text{--}}}
\expandafter\def\csname GW231018_233037_CWBMASSRATIO\endcsname{\reviewed{\text{--}}}
\expandafter\def\csname GW231020_142947_CWBMASSRATIO\endcsname{\reviewed{\text{--}}}
\expandafter\def\csname GW231024_023603_CWBMASSRATIO\endcsname{\reviewed{\text{--}}}
\expandafter\def\csname GW231025_142306_CWBMASSRATIO\endcsname{\reviewed{\text{--}}}
\expandafter\def\csname GW231026_130704_CWBMASSRATIO\endcsname{\reviewed{\text{--}}}
\expandafter\def\csname GW231028_153006_CWBMASSRATIO\endcsname{\reviewed{\text{--}}}
\expandafter\def\csname GW231029_111508_CWBMASSRATIO\endcsname{\reviewed{\text{--}}}
\expandafter\def\csname GW231102_052214_CWBMASSRATIO\endcsname{\reviewed{\text{--}}}
\expandafter\def\csname GW231102_071736_CWBMASSRATIO\endcsname{\reviewed{\text{--}}}
\expandafter\def\csname GW231102_232433_CWBMASSRATIO\endcsname{\reviewed{\text{--}}}
\expandafter\def\csname GW231104_133418_CWBMASSRATIO\endcsname{\reviewed{\text{--}}}
\expandafter\def\csname GW231108_125142_CWBMASSRATIO\endcsname{\reviewed{\text{--}}}
\expandafter\def\csname GW231110_040320_CWBMASSRATIO\endcsname{\reviewed{\text{--}}}
\expandafter\def\csname GW231113_062050_CWBMASSRATIO\endcsname{\reviewed{\text{--}}}
\expandafter\def\csname GW231113_112825_CWBMASSRATIO\endcsname{\reviewed{\text{--}}}
\expandafter\def\csname GW231113_122623_CWBMASSRATIO\endcsname{\reviewed{\text{--}}}
\expandafter\def\csname GW231113_150041_CWBMASSRATIO\endcsname{\reviewed{\text{--}}}
\expandafter\def\csname GW231113_200417_CWBMASSRATIO\endcsname{\reviewed{\text{--}}}
\expandafter\def\csname GW231114_043211_CWBMASSRATIO\endcsname{\reviewed{\text{--}}}
\expandafter\def\csname GW231118_005626_CWBMASSRATIO\endcsname{\reviewed{\text{--}}}
\expandafter\def\csname GW231118_071402_CWBMASSRATIO\endcsname{\reviewed{\text{--}}}
\expandafter\def\csname GW231118_090602_CWBMASSRATIO\endcsname{\reviewed{\text{--}}}
\expandafter\def\csname GW231119_075248_CWBMASSRATIO\endcsname{\reviewed{\text{--}}}
\expandafter\def\csname GW231120_022103_CWBMASSRATIO\endcsname{\reviewed{\text{--}}}
\expandafter\def\csname GW231123_135430_CWBMASSRATIO\endcsname{\reviewed{\text{--}}}
\expandafter\def\csname GW231126_010928_CWBMASSRATIO\endcsname{\reviewed{\text{--}}}
\expandafter\def\csname GW231127_061546_CWBMASSRATIO\endcsname{\reviewed{\text{--}}}
\expandafter\def\csname GW231127_165300_CWBMASSRATIO\endcsname{\reviewed{\text{--}}}
\expandafter\def\csname GW231129_081745_CWBMASSRATIO\endcsname{\reviewed{\text{--}}}
\expandafter\def\csname GW231204_090648_CWBMASSRATIO\endcsname{\reviewed{\text{--}}}
\expandafter\def\csname GW231206_010629_CWBMASSRATIO\endcsname{\reviewed{\text{--}}}
\expandafter\def\csname GW231206_233134_CWBMASSRATIO\endcsname{\reviewed{\text{--}}}
\expandafter\def\csname GW231206_233901_CWBMASSRATIO\endcsname{\reviewed{\text{--}}}
\expandafter\def\csname GW231213_111417_CWBMASSRATIO\endcsname{\reviewed{\text{--}}}
\expandafter\def\csname GW231220_173406_CWBMASSRATIO\endcsname{\reviewed{\text{--}}}
\expandafter\def\csname GW231221_135041_CWBMASSRATIO\endcsname{\reviewed{\text{--}}}
\expandafter\def\csname GW231223_032836_CWBMASSRATIO\endcsname{\reviewed{\text{--}}}
\expandafter\def\csname GW231223_075055_CWBMASSRATIO\endcsname{\reviewed{\text{--}}}
\expandafter\def\csname GW231223_202619_CWBMASSRATIO\endcsname{\reviewed{\text{--}}}
\expandafter\def\csname GW231224_024321_CWBMASSRATIO\endcsname{\reviewed{\text{--}}}
\expandafter\def\csname GW231226_101520_CWBMASSRATIO\endcsname{\reviewed{\text{--}}}
\expandafter\def\csname GW231230_170116_CWBMASSRATIO\endcsname{\reviewed{\text{--}}}
\expandafter\def\csname GW231231_120147_CWBMASSRATIO\endcsname{\reviewed{\text{--}}}
\expandafter\def\csname GW231231_154016_CWBMASSRATIO\endcsname{\reviewed{\text{--}}}
\expandafter\def\csname GW240104_164932_CWBMASSRATIO\endcsname{\reviewed{\text{--}}}
\expandafter\def\csname GW240105_151143_CWBMASSRATIO\endcsname{\reviewed{\text{--}}}
\expandafter\def\csname GW240107_013215_CWBMASSRATIO\endcsname{\reviewed{\text{--}}}
\expandafter\def\csname GW240109_050431_CWBMASSRATIO\endcsname{\reviewed{\text{--}}}

\expandafter\def\csname GW230517_044807_CWBCHIRPMASS\endcsname{\reviewed{\text{--}}}
\expandafter\def\csname GW230518_125908_CWBCHIRPMASS\endcsname{\reviewed{\text{--}}}
\expandafter\def\csname GW230528_145129_CWBCHIRPMASS\endcsname{\reviewed{\text{--}}}
\expandafter\def\csname GW230529_181500_CWBCHIRPMASS\endcsname{\reviewed{\text{--}}}
\expandafter\def\csname GW230531_141100_CWBCHIRPMASS\endcsname{\reviewed{\text{--}}}
\expandafter\def\csname GW230601_224134_CWBCHIRPMASS\endcsname{\reviewed{46.77}}
\expandafter\def\csname GW230603_174756_CWBCHIRPMASS\endcsname{\reviewed{\text{--}}}
\expandafter\def\csname GW230605_065343_CWBCHIRPMASS\endcsname{\reviewed{21.13}}
\expandafter\def\csname GW230606_004305_CWBCHIRPMASS\endcsname{\reviewed{37.73}}
\expandafter\def\csname GW230606_024545_CWBCHIRPMASS\endcsname{\reviewed{\text{--}}}
\expandafter\def\csname GW230606_065320_CWBCHIRPMASS\endcsname{\reviewed{\text{--}}}
\expandafter\def\csname GW230608_205047_CWBCHIRPMASS\endcsname{\reviewed{23.20}}
\expandafter\def\csname GW230609_010824_CWBCHIRPMASS\endcsname{\reviewed{28.59}}
\expandafter\def\csname GW230609_064958_CWBCHIRPMASS\endcsname{\reviewed{28.12}}
\expandafter\def\csname GW230610_061439_CWBCHIRPMASS\endcsname{\reviewed{\text{--}}}
\expandafter\def\csname GW230615_160825_CWBCHIRPMASS\endcsname{\reviewed{45.84}}
\expandafter\def\csname GW230618_102550_CWBCHIRPMASS\endcsname{\reviewed{\text{--}}}
\expandafter\def\csname GW230624_113103_CWBCHIRPMASS\endcsname{\reviewed{31.11}}
\expandafter\def\csname GW230624_214944_CWBCHIRPMASS\endcsname{\reviewed{\text{--}}}
\expandafter\def\csname GW230625_211655_CWBCHIRPMASS\endcsname{\reviewed{\text{--}}}
\expandafter\def\csname GW230627_015337_CWBCHIRPMASS\endcsname{\reviewed{7.03}}
\expandafter\def\csname GW230628_231200_CWBCHIRPMASS\endcsname{\reviewed{35.09}}
\expandafter\def\csname GW230630_070659_CWBCHIRPMASS\endcsname{\reviewed{\text{--}}}
\expandafter\def\csname GW230630_125806_CWBCHIRPMASS\endcsname{\reviewed{30.59}}
\expandafter\def\csname GW230630_234532_CWBCHIRPMASS\endcsname{\reviewed{\text{--}}}
\expandafter\def\csname GW230702_162025_CWBCHIRPMASS\endcsname{\reviewed{\text{--}}}
\expandafter\def\csname GW230702_185453_CWBCHIRPMASS\endcsname{\reviewed{35.40}}
\expandafter\def\csname GW230704_021211_CWBCHIRPMASS\endcsname{\reviewed{\text{--}}}
\expandafter\def\csname GW230704_212616_CWBCHIRPMASS\endcsname{\reviewed{41.77}}
\expandafter\def\csname GW230706_104333_CWBCHIRPMASS\endcsname{\reviewed{\text{--}}}
\expandafter\def\csname GW230707_124047_CWBCHIRPMASS\endcsname{\reviewed{35.26}}
\expandafter\def\csname GW230708_053705_CWBCHIRPMASS\endcsname{\reviewed{\text{--}}}
\expandafter\def\csname GW230708_071859_CWBCHIRPMASS\endcsname{\reviewed{35.06}}
\expandafter\def\csname GW230708_230935_CWBCHIRPMASS\endcsname{\reviewed{58.77}}
\expandafter\def\csname GW230709_063445_CWBCHIRPMASS\endcsname{\reviewed{25.74}}
\expandafter\def\csname GW230709_122727_CWBCHIRPMASS\endcsname{\reviewed{35.91}}
\expandafter\def\csname GW230712_090405_CWBCHIRPMASS\endcsname{\reviewed{24.27}}
\expandafter\def\csname GW230717_102139_CWBCHIRPMASS\endcsname{\reviewed{\text{--}}}
\expandafter\def\csname GW230721_222634_CWBCHIRPMASS\endcsname{\reviewed{68.26}}
\expandafter\def\csname GW230723_084820_CWBCHIRPMASS\endcsname{\reviewed{35.10}}
\expandafter\def\csname GW230723_101834_CWBCHIRPMASS\endcsname{\reviewed{\text{--}}}
\expandafter\def\csname GW230726_002940_CWBCHIRPMASS\endcsname{\reviewed{\text{--}}}
\expandafter\def\csname GW230728_083628_CWBCHIRPMASS\endcsname{\reviewed{\text{--}}}
\expandafter\def\csname GW230729_082317_CWBCHIRPMASS\endcsname{\reviewed{\text{--}}}
\expandafter\def\csname GW230731_215307_CWBCHIRPMASS\endcsname{\reviewed{\text{--}}}
\expandafter\def\csname GW230803_033412_CWBCHIRPMASS\endcsname{\reviewed{46.90}}
\expandafter\def\csname GW230805_034249_CWBCHIRPMASS\endcsname{\reviewed{43.52}}
\expandafter\def\csname GW230806_204041_CWBCHIRPMASS\endcsname{\reviewed{37.68}}
\expandafter\def\csname GW230807_205045_CWBCHIRPMASS\endcsname{\reviewed{37.37}}
\expandafter\def\csname GW230811_032116_CWBCHIRPMASS\endcsname{\reviewed{36.11}}
\expandafter\def\csname GW230814_061920_CWBCHIRPMASS\endcsname{\reviewed{30.88}}
\expandafter\def\csname GW230814_230901_CWBCHIRPMASS\endcsname{\reviewed{\text{--}}}
\expandafter\def\csname GW230817_212349_CWBCHIRPMASS\endcsname{\reviewed{\text{--}}}
\expandafter\def\csname GW230819_171910_CWBCHIRPMASS\endcsname{\reviewed{44.09}}
\expandafter\def\csname GW230820_212515_CWBCHIRPMASS\endcsname{\reviewed{30.38}}
\expandafter\def\csname GW230822_230337_CWBCHIRPMASS\endcsname{\reviewed{24.69}}
\expandafter\def\csname GW230823_142524_CWBCHIRPMASS\endcsname{\reviewed{\text{--}}}
\expandafter\def\csname GW230824_033047_CWBCHIRPMASS\endcsname{\reviewed{39.94}}
\expandafter\def\csname GW230824_135331_CWBCHIRPMASS\endcsname{\reviewed{113.95}}
\expandafter\def\csname GW230825_041334_CWBCHIRPMASS\endcsname{\reviewed{18.58}}
\expandafter\def\csname GW230830_064744_CWBCHIRPMASS\endcsname{\reviewed{\text{--}}}
\expandafter\def\csname GW230831_015414_CWBCHIRPMASS\endcsname{\reviewed{43.53}}
\expandafter\def\csname GW230831_134621_CWBCHIRPMASS\endcsname{\reviewed{\text{--}}}
\expandafter\def\csname GW230902_122814_CWBCHIRPMASS\endcsname{\reviewed{52.48}}
\expandafter\def\csname GW230902_150325_CWBCHIRPMASS\endcsname{\reviewed{\text{--}}}
\expandafter\def\csname GW230902_172430_CWBCHIRPMASS\endcsname{\reviewed{\text{--}}}
\expandafter\def\csname GW230902_224555_CWBCHIRPMASS\endcsname{\reviewed{\text{--}}}
\expandafter\def\csname GW230904_051013_CWBCHIRPMASS\endcsname{\reviewed{\text{--}}}
\expandafter\def\csname GW230904_152545_CWBCHIRPMASS\endcsname{\reviewed{\text{--}}}
\expandafter\def\csname GW230911_195324_CWBCHIRPMASS\endcsname{\reviewed{\text{--}}}
\expandafter\def\csname GW230914_111401_CWBCHIRPMASS\endcsname{\reviewed{53.29}}
\expandafter\def\csname GW230919_215712_CWBCHIRPMASS\endcsname{\reviewed{27.99}}
\expandafter\def\csname GW230920_064709_CWBCHIRPMASS\endcsname{\reviewed{\text{--}}}
\expandafter\def\csname GW230920_071124_CWBCHIRPMASS\endcsname{\reviewed{27.78}}
\expandafter\def\csname GW230922_020344_CWBCHIRPMASS\endcsname{\reviewed{38.92}}
\expandafter\def\csname GW230922_040658_CWBCHIRPMASS\endcsname{\reviewed{70.03}}
\expandafter\def\csname GW230924_124453_CWBCHIRPMASS\endcsname{\reviewed{31.37}}
\expandafter\def\csname GW230925_143957_CWBCHIRPMASS\endcsname{\reviewed{62.22}}
\expandafter\def\csname GW230927_043729_CWBCHIRPMASS\endcsname{\reviewed{45.31}}
\expandafter\def\csname GW230927_153832_CWBCHIRPMASS\endcsname{\reviewed{23.77}}
\expandafter\def\csname GW230928_215827_CWBCHIRPMASS\endcsname{\reviewed{34.19}}
\expandafter\def\csname GW230930_110730_CWBCHIRPMASS\endcsname{\reviewed{48.43}}
\expandafter\def\csname GW231001_140220_CWBCHIRPMASS\endcsname{\reviewed{52.52}}
\expandafter\def\csname GW231002_143916_CWBCHIRPMASS\endcsname{\reviewed{\text{--}}}
\expandafter\def\csname GW231004_232346_CWBCHIRPMASS\endcsname{\reviewed{70.78}}
\expandafter\def\csname GW231005_021030_CWBCHIRPMASS\endcsname{\reviewed{48.40}}
\expandafter\def\csname GW231005_091549_CWBCHIRPMASS\endcsname{\reviewed{35.87}}
\expandafter\def\csname GW231005_144455_CWBCHIRPMASS\endcsname{\reviewed{\text{--}}}
\expandafter\def\csname GW231007_134720_CWBCHIRPMASS\endcsname{\reviewed{\text{--}}}
\expandafter\def\csname GW231008_142521_CWBCHIRPMASS\endcsname{\reviewed{\text{--}}}
\expandafter\def\csname GW231013_135504_CWBCHIRPMASS\endcsname{\reviewed{\text{--}}}
\expandafter\def\csname GW231014_040532_CWBCHIRPMASS\endcsname{\reviewed{31.43}}
\expandafter\def\csname GW231018_233037_CWBCHIRPMASS\endcsname{\reviewed{\text{--}}}
\expandafter\def\csname GW231020_142947_CWBCHIRPMASS\endcsname{\reviewed{\text{--}}}
\expandafter\def\csname GW231024_023603_CWBCHIRPMASS\endcsname{\reviewed{\text{--}}}
\expandafter\def\csname GW231025_142306_CWBCHIRPMASS\endcsname{\reviewed{35.33}}
\expandafter\def\csname GW231026_130704_CWBCHIRPMASS\endcsname{\reviewed{\text{--}}}
\expandafter\def\csname GW231028_153006_CWBCHIRPMASS\endcsname{\reviewed{65.00}}
\expandafter\def\csname GW231029_111508_CWBCHIRPMASS\endcsname{\reviewed{\text{--}}}
\expandafter\def\csname GW231102_052214_CWBCHIRPMASS\endcsname{\reviewed{31.10}}
\expandafter\def\csname GW231102_071736_CWBCHIRPMASS\endcsname{\reviewed{55.92}}
\expandafter\def\csname GW231102_232433_CWBCHIRPMASS\endcsname{\reviewed{\text{--}}}
\expandafter\def\csname GW231104_133418_CWBCHIRPMASS\endcsname{\reviewed{\text{--}}}
\expandafter\def\csname GW231108_125142_CWBCHIRPMASS\endcsname{\reviewed{26.60}}
\expandafter\def\csname GW231110_040320_CWBCHIRPMASS\endcsname{\reviewed{\text{--}}}
\expandafter\def\csname GW231113_062050_CWBCHIRPMASS\endcsname{\reviewed{\text{--}}}
\expandafter\def\csname GW231113_112825_CWBCHIRPMASS\endcsname{\reviewed{\text{--}}}
\expandafter\def\csname GW231113_122623_CWBCHIRPMASS\endcsname{\reviewed{\text{--}}}
\expandafter\def\csname GW231113_150041_CWBCHIRPMASS\endcsname{\reviewed{45.43}}
\expandafter\def\csname GW231113_200417_CWBCHIRPMASS\endcsname{\reviewed{\text{--}}}
\expandafter\def\csname GW231114_043211_CWBCHIRPMASS\endcsname{\reviewed{\text{--}}}
\expandafter\def\csname GW231118_005626_CWBCHIRPMASS\endcsname{\reviewed{\text{--}}}
\expandafter\def\csname GW231118_071402_CWBCHIRPMASS\endcsname{\reviewed{30.78}}
\expandafter\def\csname GW231118_090602_CWBCHIRPMASS\endcsname{\reviewed{\text{--}}}
\expandafter\def\csname GW231119_075248_CWBCHIRPMASS\endcsname{\reviewed{45.95}}
\expandafter\def\csname GW231120_022103_CWBCHIRPMASS\endcsname{\reviewed{\text{--}}}
\expandafter\def\csname GW231123_135430_CWBCHIRPMASS\endcsname{\reviewed{61.70}}
\expandafter\def\csname GW231126_010928_CWBCHIRPMASS\endcsname{\reviewed{34.90}}
\expandafter\def\csname GW231127_061546_CWBCHIRPMASS\endcsname{\reviewed{\text{--}}}
\expandafter\def\csname GW231127_165300_CWBCHIRPMASS\endcsname{\reviewed{37.52}}
\expandafter\def\csname GW231129_081745_CWBCHIRPMASS\endcsname{\reviewed{35.37}}
\expandafter\def\csname GW231204_090648_CWBCHIRPMASS\endcsname{\reviewed{\text{--}}}
\expandafter\def\csname GW231206_010629_CWBCHIRPMASS\endcsname{\reviewed{49.19}}
\expandafter\def\csname GW231206_233134_CWBCHIRPMASS\endcsname{\reviewed{39.09}}
\expandafter\def\csname GW231206_233901_CWBCHIRPMASS\endcsname{\reviewed{44.65}}
\expandafter\def\csname GW231213_111417_CWBCHIRPMASS\endcsname{\reviewed{33.14}}
\expandafter\def\csname GW231220_173406_CWBCHIRPMASS\endcsname{\reviewed{22.65}}
\expandafter\def\csname GW231221_135041_CWBCHIRPMASS\endcsname{\reviewed{28.58}}
\expandafter\def\csname GW231223_032836_CWBCHIRPMASS\endcsname{\reviewed{32.13}}
\expandafter\def\csname GW231223_075055_CWBCHIRPMASS\endcsname{\reviewed{\text{--}}}
\expandafter\def\csname GW231223_202619_CWBCHIRPMASS\endcsname{\reviewed{\text{--}}}
\expandafter\def\csname GW231224_024321_CWBCHIRPMASS\endcsname{\reviewed{\text{--}}}
\expandafter\def\csname GW231226_101520_CWBCHIRPMASS\endcsname{\reviewed{57.89}}
\expandafter\def\csname GW231230_170116_CWBCHIRPMASS\endcsname{\reviewed{42.29}}
\expandafter\def\csname GW231231_120147_CWBCHIRPMASS\endcsname{\reviewed{39.30}}
\expandafter\def\csname GW231231_154016_CWBCHIRPMASS\endcsname{\reviewed{\text{--}}}
\expandafter\def\csname GW240104_164932_CWBCHIRPMASS\endcsname{\reviewed{\text{--}}}
\expandafter\def\csname GW240105_151143_CWBCHIRPMASS\endcsname{\reviewed{\text{--}}}
\expandafter\def\csname GW240107_013215_CWBCHIRPMASS\endcsname{\reviewed{32.00}}
\expandafter\def\csname GW240109_050431_CWBCHIRPMASS\endcsname{\reviewed{\text{--}}}

\expandafter\def\csname GW230517_044807_GSTLALMASSONE\endcsname{\reviewed{195.86}}
\expandafter\def\csname GW230518_125908_GSTLALMASSONE\endcsname{\reviewed{4.90}}
\expandafter\def\csname GW230528_145129_GSTLALMASSONE\endcsname{\reviewed{131.68}}
\expandafter\def\csname GW230529_181500_GSTLALMASSONE\endcsname{\reviewed{3.35}}
\expandafter\def\csname GW230531_141100_GSTLALMASSONE\endcsname{\reviewed{\text{--}}}
\expandafter\def\csname GW230601_224134_GSTLALMASSONE\endcsname{\reviewed{116.16}}
\expandafter\def\csname GW230603_174756_GSTLALMASSONE\endcsname{\reviewed{\text{--}}}
\expandafter\def\csname GW230605_065343_GSTLALMASSONE\endcsname{\reviewed{23.73}}
\expandafter\def\csname GW230606_004305_GSTLALMASSONE\endcsname{\reviewed{46.32}}
\expandafter\def\csname GW230606_024545_GSTLALMASSONE\endcsname{\reviewed{54.75}}
\expandafter\def\csname GW230606_065320_GSTLALMASSONE\endcsname{\reviewed{176.43}}
\expandafter\def\csname GW230608_205047_GSTLALMASSONE\endcsname{\reviewed{76.48}}
\expandafter\def\csname GW230609_010824_GSTLALMASSONE\endcsname{\reviewed{76.48}}
\expandafter\def\csname GW230609_064958_GSTLALMASSONE\endcsname{\reviewed{40.86}}
\expandafter\def\csname GW230610_061439_GSTLALMASSONE\endcsname{\reviewed{274.67}}
\expandafter\def\csname GW230615_160825_GSTLALMASSONE\endcsname{\reviewed{183.96}}
\expandafter\def\csname GW230618_102550_GSTLALMASSONE\endcsname{\reviewed{116.16}}
\expandafter\def\csname GW230624_113103_GSTLALMASSONE\endcsname{\reviewed{36.05}}
\expandafter\def\csname GW230624_214944_GSTLALMASSONE\endcsname{\reviewed{36.05}}
\expandafter\def\csname GW230625_211655_GSTLALMASSONE\endcsname{\reviewed{54.75}}
\expandafter\def\csname GW230627_015337_GSTLALMASSONE\endcsname{\reviewed{14.68}}
\expandafter\def\csname GW230628_231200_GSTLALMASSONE\endcsname{\reviewed{42.60}}
\expandafter\def\csname GW230630_070659_GSTLALMASSONE\endcsname{\reviewed{389.38}}
\expandafter\def\csname GW230630_125806_GSTLALMASSONE\endcsname{\reviewed{90.40}}
\expandafter\def\csname GW230630_234532_GSTLALMASSONE\endcsname{\reviewed{13.22}}
\expandafter\def\csname GW230702_162025_GSTLALMASSONE\endcsname{\reviewed{162.28}}
\expandafter\def\csname GW230702_185453_GSTLALMASSONE\endcsname{\reviewed{76.48}}
\expandafter\def\csname GW230704_021211_GSTLALMASSONE\endcsname{\reviewed{40.86}}
\expandafter\def\csname GW230704_212616_GSTLALMASSONE\endcsname{\reviewed{176.43}}
\expandafter\def\csname GW230706_104333_GSTLALMASSONE\endcsname{\reviewed{21.83}}
\expandafter\def\csname GW230707_124047_GSTLALMASSONE\endcsname{\reviewed{76.48}}
\expandafter\def\csname GW230708_053705_GSTLALMASSONE\endcsname{\reviewed{39.19}}
\expandafter\def\csname GW230708_071859_GSTLALMASSONE\endcsname{\reviewed{59.52}}
\expandafter\def\csname GW230708_230935_GSTLALMASSONE\endcsname{\reviewed{106.85}}
\expandafter\def\csname GW230709_063445_GSTLALMASSONE\endcsname{\reviewed{76.48}}
\expandafter\def\csname GW230709_122727_GSTLALMASSONE\endcsname{\reviewed{76.48}}
\expandafter\def\csname GW230712_090405_GSTLALMASSONE\endcsname{\reviewed{28.05}}
\expandafter\def\csname GW230717_102139_GSTLALMASSONE\endcsname{\reviewed{34.57}}
\expandafter\def\csname GW230721_222634_GSTLALMASSONE\endcsname{\reviewed{\text{--}}}
\expandafter\def\csname GW230723_084820_GSTLALMASSONE\endcsname{\reviewed{\text{--}}}
\expandafter\def\csname GW230723_101834_GSTLALMASSONE\endcsname{\reviewed{16.99}}
\expandafter\def\csname GW230726_002940_GSTLALMASSONE\endcsname{\reviewed{42.60}}
\expandafter\def\csname GW230728_083628_GSTLALMASSONE\endcsname{\reviewed{146.18}}
\expandafter\def\csname GW230729_082317_GSTLALMASSONE\endcsname{\reviewed{28.05}}
\expandafter\def\csname GW230731_215307_GSTLALMASSONE\endcsname{\reviewed{16.64}}
\expandafter\def\csname GW230803_033412_GSTLALMASSONE\endcsname{\reviewed{76.48}}
\expandafter\def\csname GW230805_034249_GSTLALMASSONE\endcsname{\reviewed{50.36}}
\expandafter\def\csname GW230806_204041_GSTLALMASSONE\endcsname{\reviewed{79.75}}
\expandafter\def\csname GW230807_205045_GSTLALMASSONE\endcsname{\reviewed{106.85}}
\expandafter\def\csname GW230811_032116_GSTLALMASSONE\endcsname{\reviewed{39.19}}
\expandafter\def\csname GW230814_061920_GSTLALMASSONE\endcsname{\reviewed{106.85}}
\expandafter\def\csname GW230814_230901_GSTLALMASSONE\endcsname{\reviewed{30.50}}
\expandafter\def\csname GW230817_212349_GSTLALMASSONE\endcsname{\reviewed{64.71}}
\expandafter\def\csname GW230819_171910_GSTLALMASSONE\endcsname{\reviewed{90.40}}
\expandafter\def\csname GW230820_212515_GSTLALMASSONE\endcsname{\reviewed{106.85}}
\expandafter\def\csname GW230822_230337_GSTLALMASSONE\endcsname{\reviewed{79.75}}
\expandafter\def\csname GW230823_142524_GSTLALMASSONE\endcsname{\reviewed{\text{--}}}
\expandafter\def\csname GW230824_033047_GSTLALMASSONE\endcsname{\reviewed{76.48}}
\expandafter\def\csname GW230824_135331_GSTLALMASSONE\endcsname{\reviewed{\text{--}}}
\expandafter\def\csname GW230825_041334_GSTLALMASSONE\endcsname{\reviewed{64.71}}
\expandafter\def\csname GW230830_064744_GSTLALMASSONE\endcsname{\reviewed{54.75}}
\expandafter\def\csname GW230831_015414_GSTLALMASSONE\endcsname{\reviewed{59.52}}
\expandafter\def\csname GW230831_134621_GSTLALMASSONE\endcsname{\reviewed{11.18}}
\expandafter\def\csname GW230902_122814_GSTLALMASSONE\endcsname{\reviewed{\text{--}}}
\expandafter\def\csname GW230902_150325_GSTLALMASSONE\endcsname{\reviewed{176.43}}
\expandafter\def\csname GW230902_172430_GSTLALMASSONE\endcsname{\reviewed{23.73}}
\expandafter\def\csname GW230902_224555_GSTLALMASSONE\endcsname{\reviewed{90.40}}
\expandafter\def\csname GW230904_051013_GSTLALMASSONE\endcsname{\reviewed{10.51}}
\expandafter\def\csname GW230904_152545_GSTLALMASSONE\endcsname{\reviewed{\text{--}}}
\expandafter\def\csname GW230911_195324_GSTLALMASSONE\endcsname{\reviewed{36.05}}
\expandafter\def\csname GW230914_111401_GSTLALMASSONE\endcsname{\reviewed{83.15}}
\expandafter\def\csname GW230919_215712_GSTLALMASSONE\endcsname{\reviewed{34.57}}
\expandafter\def\csname GW230920_064709_GSTLALMASSONE\endcsname{\reviewed{23.98}}
\expandafter\def\csname GW230920_071124_GSTLALMASSONE\endcsname{\reviewed{42.60}}
\expandafter\def\csname GW230922_020344_GSTLALMASSONE\endcsname{\reviewed{50.36}}
\expandafter\def\csname GW230922_040658_GSTLALMASSONE\endcsname{\reviewed{172.78}}
\expandafter\def\csname GW230924_124453_GSTLALMASSONE\endcsname{\reviewed{39.19}}
\expandafter\def\csname GW230925_143957_GSTLALMASSONE\endcsname{\reviewed{\text{--}}}
\expandafter\def\csname GW230927_043729_GSTLALMASSONE\endcsname{\reviewed{46.32}}
\expandafter\def\csname GW230927_153832_GSTLALMASSONE\endcsname{\reviewed{23.73}}
\expandafter\def\csname GW230928_215827_GSTLALMASSONE\endcsname{\reviewed{79.75}}
\expandafter\def\csname GW230930_110730_GSTLALMASSONE\endcsname{\reviewed{54.75}}
\expandafter\def\csname GW231001_140220_GSTLALMASSONE\endcsname{\reviewed{162.28}}
\expandafter\def\csname GW231002_143916_GSTLALMASSONE\endcsname{\reviewed{98.28}}
\expandafter\def\csname GW231004_232346_GSTLALMASSONE\endcsname{\reviewed{90.40}}
\expandafter\def\csname GW231005_021030_GSTLALMASSONE\endcsname{\reviewed{195.86}}
\expandafter\def\csname GW231005_091549_GSTLALMASSONE\endcsname{\reviewed{36.05}}
\expandafter\def\csname GW231005_144455_GSTLALMASSONE\endcsname{\reviewed{\text{--}}}
\expandafter\def\csname GW231007_134720_GSTLALMASSONE\endcsname{\reviewed{59.52}}
\expandafter\def\csname GW231008_142521_GSTLALMASSONE\endcsname{\reviewed{48.29}}
\expandafter\def\csname GW231013_135504_GSTLALMASSONE\endcsname{\reviewed{\text{--}}}
\expandafter\def\csname GW231014_040532_GSTLALMASSONE\endcsname{\reviewed{25.80}}
\expandafter\def\csname GW231018_233037_GSTLALMASSONE\endcsname{\reviewed{14.37}}
\expandafter\def\csname GW231020_142947_GSTLALMASSONE\endcsname{\reviewed{25.80}}
\expandafter\def\csname GW231024_023603_GSTLALMASSONE\endcsname{\reviewed{116.16}}
\expandafter\def\csname GW231025_142306_GSTLALMASSONE\endcsname{\reviewed{90.40}}
\expandafter\def\csname GW231026_130704_GSTLALMASSONE\endcsname{\reviewed{59.52}}
\expandafter\def\csname GW231028_153006_GSTLALMASSONE\endcsname{\reviewed{149.27}}
\expandafter\def\csname GW231029_111508_GSTLALMASSONE\endcsname{\reviewed{116.16}}
\expandafter\def\csname GW231102_052214_GSTLALMASSONE\endcsname{\reviewed{\text{--}}}
\expandafter\def\csname GW231102_071736_GSTLALMASSONE\endcsname{\reviewed{98.28}}
\expandafter\def\csname GW231102_232433_GSTLALMASSONE\endcsname{\reviewed{\text{--}}}
\expandafter\def\csname GW231104_133418_GSTLALMASSONE\endcsname{\reviewed{16.99}}
\expandafter\def\csname GW231108_125142_GSTLALMASSONE\endcsname{\reviewed{33.15}}
\expandafter\def\csname GW231110_040320_GSTLALMASSONE\endcsname{\reviewed{28.05}}
\expandafter\def\csname GW231113_062050_GSTLALMASSONE\endcsname{\reviewed{76.48}}
\expandafter\def\csname GW231113_112825_GSTLALMASSONE\endcsname{\reviewed{67.47}}
\expandafter\def\csname GW231113_122623_GSTLALMASSONE\endcsname{\reviewed{57.08}}
\expandafter\def\csname GW231113_150041_GSTLALMASSONE\endcsname{\reviewed{70.35}}
\expandafter\def\csname GW231113_200417_GSTLALMASSONE\endcsname{\reviewed{33.85}}
\expandafter\def\csname GW231114_043211_GSTLALMASSONE\endcsname{\reviewed{23.73}}
\expandafter\def\csname GW231118_005626_GSTLALMASSONE\endcsname{\reviewed{28.05}}
\expandafter\def\csname GW231118_071402_GSTLALMASSONE\endcsname{\reviewed{59.52}}
\expandafter\def\csname GW231118_090602_GSTLALMASSONE\endcsname{\reviewed{25.80}}
\expandafter\def\csname GW231119_075248_GSTLALMASSONE\endcsname{\reviewed{70.35}}
\expandafter\def\csname GW231120_022103_GSTLALMASSONE\endcsname{\reviewed{12.16}}
\expandafter\def\csname GW231123_135430_GSTLALMASSONE\endcsname{\reviewed{219.97}}
\expandafter\def\csname GW231126_010928_GSTLALMASSONE\endcsname{\reviewed{54.75}}
\expandafter\def\csname GW231127_061546_GSTLALMASSONE\endcsname{\reviewed{67.47}}
\expandafter\def\csname GW231127_165300_GSTLALMASSONE\endcsname{\reviewed{76.48}}
\expandafter\def\csname GW231129_081745_GSTLALMASSONE\endcsname{\reviewed{59.52}}
\expandafter\def\csname GW231204_090648_GSTLALMASSONE\endcsname{\reviewed{191.81}}
\expandafter\def\csname GW231206_010629_GSTLALMASSONE\endcsname{\reviewed{98.28}}
\expandafter\def\csname GW231206_233134_GSTLALMASSONE\endcsname{\reviewed{46.32}}
\expandafter\def\csname GW231206_233901_GSTLALMASSONE\endcsname{\reviewed{42.60}}
\expandafter\def\csname GW231213_111417_GSTLALMASSONE\endcsname{\reviewed{48.29}}
\expandafter\def\csname GW231220_173406_GSTLALMASSONE\endcsname{\reviewed{83.15}}
\expandafter\def\csname GW231221_135041_GSTLALMASSONE\endcsname{\reviewed{67.47}}
\expandafter\def\csname GW231223_032836_GSTLALMASSONE\endcsname{\reviewed{64.71}}
\expandafter\def\csname GW231223_075055_GSTLALMASSONE\endcsname{\reviewed{25.80}}
\expandafter\def\csname GW231223_202619_GSTLALMASSONE\endcsname{\reviewed{13.22}}
\expandafter\def\csname GW231224_024321_GSTLALMASSONE\endcsname{\reviewed{15.63}}
\expandafter\def\csname GW231226_101520_GSTLALMASSONE\endcsname{\reviewed{54.75}}
\expandafter\def\csname GW231230_170116_GSTLALMASSONE\endcsname{\reviewed{76.48}}
\expandafter\def\csname GW231231_120147_GSTLALMASSONE\endcsname{\reviewed{48.29}}
\expandafter\def\csname GW231231_154016_GSTLALMASSONE\endcsname{\reviewed{28.05}}
\expandafter\def\csname GW240104_164932_GSTLALMASSONE\endcsname{\reviewed{54.75}}
\expandafter\def\csname GW240105_151143_GSTLALMASSONE\endcsname{\reviewed{\text{--}}}
\expandafter\def\csname GW240107_013215_GSTLALMASSONE\endcsname{\reviewed{90.40}}
\expandafter\def\csname GW240109_050431_GSTLALMASSONE\endcsname{\reviewed{33.15}}

\expandafter\def\csname GW230517_044807_GSTLALMASSTWO\endcsname{\reviewed{121.12}}
\expandafter\def\csname GW230518_125908_GSTLALMASSTWO\endcsname{\reviewed{2.37}}
\expandafter\def\csname GW230528_145129_GSTLALMASSTWO\endcsname{\reviewed{149.27}}
\expandafter\def\csname GW230529_181500_GSTLALMASSTWO\endcsname{\reviewed{1.66}}
\expandafter\def\csname GW230531_141100_GSTLALMASSTWO\endcsname{\reviewed{\text{--}}}
\expandafter\def\csname GW230601_224134_GSTLALMASSTWO\endcsname{\reviewed{79.75}}
\expandafter\def\csname GW230603_174756_GSTLALMASSTWO\endcsname{\reviewed{\text{--}}}
\expandafter\def\csname GW230605_065343_GSTLALMASSTWO\endcsname{\reviewed{12.16}}
\expandafter\def\csname GW230606_004305_GSTLALMASSTWO\endcsname{\reviewed{40.86}}
\expandafter\def\csname GW230606_024545_GSTLALMASSTWO\endcsname{\reviewed{29.25}}
\expandafter\def\csname GW230606_065320_GSTLALMASSTWO\endcsname{\reviewed{149.27}}
\expandafter\def\csname GW230608_205047_GSTLALMASSTWO\endcsname{\reviewed{40.86}}
\expandafter\def\csname GW230609_010824_GSTLALMASSTWO\endcsname{\reviewed{34.57}}
\expandafter\def\csname GW230609_064958_GSTLALMASSTWO\endcsname{\reviewed{46.32}}
\expandafter\def\csname GW230610_061439_GSTLALMASSTWO\endcsname{\reviewed{229.72}}
\expandafter\def\csname GW230615_160825_GSTLALMASSTWO\endcsname{\reviewed{162.28}}
\expandafter\def\csname GW230618_102550_GSTLALMASSTWO\endcsname{\reviewed{57.08}}
\expandafter\def\csname GW230624_113103_GSTLALMASSTWO\endcsname{\reviewed{21.83}}
\expandafter\def\csname GW230624_214944_GSTLALMASSTWO\endcsname{\reviewed{8.70}}
\expandafter\def\csname GW230625_211655_GSTLALMASSTWO\endcsname{\reviewed{57.08}}
\expandafter\def\csname GW230627_015337_GSTLALMASSTWO\endcsname{\reviewed{4.02}}
\expandafter\def\csname GW230628_231200_GSTLALMASSTWO\endcsname{\reviewed{40.86}}
\expandafter\def\csname GW230630_070659_GSTLALMASSTWO\endcsname{\reviewed{218.21}}
\expandafter\def\csname GW230630_125806_GSTLALMASSTWO\endcsname{\reviewed{67.47}}
\expandafter\def\csname GW230630_234532_GSTLALMASSTWO\endcsname{\reviewed{7.52}}
\expandafter\def\csname GW230702_162025_GSTLALMASSTWO\endcsname{\reviewed{111.41}}
\expandafter\def\csname GW230702_185453_GSTLALMASSTWO\endcsname{\reviewed{17.71}}
\expandafter\def\csname GW230704_021211_GSTLALMASSTWO\endcsname{\reviewed{30.50}}
\expandafter\def\csname GW230704_212616_GSTLALMASSTWO\endcsname{\reviewed{155.64}}
\expandafter\def\csname GW230706_104333_GSTLALMASSTWO\endcsname{\reviewed{15.63}}
\expandafter\def\csname GW230707_124047_GSTLALMASSTWO\endcsname{\reviewed{67.47}}
\expandafter\def\csname GW230708_053705_GSTLALMASSTWO\endcsname{\reviewed{34.57}}
\expandafter\def\csname GW230708_071859_GSTLALMASSTWO\endcsname{\reviewed{48.29}}
\expandafter\def\csname GW230708_230935_GSTLALMASSTWO\endcsname{\reviewed{57.08}}
\expandafter\def\csname GW230709_063445_GSTLALMASSTWO\endcsname{\reviewed{67.47}}
\expandafter\def\csname GW230709_122727_GSTLALMASSTWO\endcsname{\reviewed{57.08}}
\expandafter\def\csname GW230712_090405_GSTLALMASSTWO\endcsname{\reviewed{18.47}}
\expandafter\def\csname GW230717_102139_GSTLALMASSTWO\endcsname{\reviewed{36.05}}
\expandafter\def\csname GW230721_222634_GSTLALMASSTWO\endcsname{\reviewed{\text{--}}}
\expandafter\def\csname GW230723_084820_GSTLALMASSTWO\endcsname{\reviewed{\text{--}}}
\expandafter\def\csname GW230723_101834_GSTLALMASSTWO\endcsname{\reviewed{16.99}}
\expandafter\def\csname GW230726_002940_GSTLALMASSTWO\endcsname{\reviewed{40.86}}
\expandafter\def\csname GW230728_083628_GSTLALMASSTWO\endcsname{\reviewed{169.21}}
\expandafter\def\csname GW230729_082317_GSTLALMASSTWO\endcsname{\reviewed{6.23}}
\expandafter\def\csname GW230731_215307_GSTLALMASSTWO\endcsname{\reviewed{7.36}}
\expandafter\def\csname GW230803_033412_GSTLALMASSTWO\endcsname{\reviewed{29.25}}
\expandafter\def\csname GW230805_034249_GSTLALMASSTWO\endcsname{\reviewed{29.25}}
\expandafter\def\csname GW230806_204041_GSTLALMASSTWO\endcsname{\reviewed{90.40}}
\expandafter\def\csname GW230807_205045_GSTLALMASSTWO\endcsname{\reviewed{106.85}}
\expandafter\def\csname GW230811_032116_GSTLALMASSTWO\endcsname{\reviewed{40.86}}
\expandafter\def\csname GW230814_061920_GSTLALMASSTWO\endcsname{\reviewed{94.26}}
\expandafter\def\csname GW230814_230901_GSTLALMASSTWO\endcsname{\reviewed{34.57}}
\expandafter\def\csname GW230817_212349_GSTLALMASSTWO\endcsname{\reviewed{29.25}}
\expandafter\def\csname GW230819_171910_GSTLALMASSTWO\endcsname{\reviewed{94.26}}
\expandafter\def\csname GW230820_212515_GSTLALMASSTWO\endcsname{\reviewed{20.94}}
\expandafter\def\csname GW230822_230337_GSTLALMASSTWO\endcsname{\reviewed{90.40}}
\expandafter\def\csname GW230823_142524_GSTLALMASSTWO\endcsname{\reviewed{\text{--}}}
\expandafter\def\csname GW230824_033047_GSTLALMASSTWO\endcsname{\reviewed{79.75}}
\expandafter\def\csname GW230824_135331_GSTLALMASSTWO\endcsname{\reviewed{\text{--}}}
\expandafter\def\csname GW230825_041334_GSTLALMASSTWO\endcsname{\reviewed{67.47}}
\expandafter\def\csname GW230830_064744_GSTLALMASSTWO\endcsname{\reviewed{29.25}}
\expandafter\def\csname GW230831_015414_GSTLALMASSTWO\endcsname{\reviewed{67.47}}
\expandafter\def\csname GW230831_134621_GSTLALMASSTWO\endcsname{\reviewed{12.16}}
\expandafter\def\csname GW230902_122814_GSTLALMASSTWO\endcsname{\reviewed{\text{--}}}
\expandafter\def\csname GW230902_150325_GSTLALMASSTWO\endcsname{\reviewed{183.96}}
\expandafter\def\csname GW230902_172430_GSTLALMASSTWO\endcsname{\reviewed{6.77}}
\expandafter\def\csname GW230902_224555_GSTLALMASSTWO\endcsname{\reviewed{57.08}}
\expandafter\def\csname GW230904_051013_GSTLALMASSTWO\endcsname{\reviewed{10.29}}
\expandafter\def\csname GW230904_152545_GSTLALMASSTWO\endcsname{\reviewed{\text{--}}}
\expandafter\def\csname GW230911_195324_GSTLALMASSTWO\endcsname{\reviewed{34.57}}
\expandafter\def\csname GW230914_111401_GSTLALMASSTWO\endcsname{\reviewed{79.75}}
\expandafter\def\csname GW230919_215712_GSTLALMASSTWO\endcsname{\reviewed{28.05}}
\expandafter\def\csname GW230920_064709_GSTLALMASSTWO\endcsname{\reviewed{1.42}}
\expandafter\def\csname GW230920_071124_GSTLALMASSTWO\endcsname{\reviewed{40.86}}
\expandafter\def\csname GW230922_020344_GSTLALMASSTWO\endcsname{\reviewed{40.86}}
\expandafter\def\csname GW230922_040658_GSTLALMASSTWO\endcsname{\reviewed{62.06}}
\expandafter\def\csname GW230924_124453_GSTLALMASSTWO\endcsname{\reviewed{34.57}}
\expandafter\def\csname GW230925_143957_GSTLALMASSTWO\endcsname{\reviewed{\text{--}}}
\expandafter\def\csname GW230927_043729_GSTLALMASSTWO\endcsname{\reviewed{48.29}}
\expandafter\def\csname GW230927_153832_GSTLALMASSTWO\endcsname{\reviewed{21.83}}
\expandafter\def\csname GW230928_215827_GSTLALMASSTWO\endcsname{\reviewed{76.48}}
\expandafter\def\csname GW230930_110730_GSTLALMASSTWO\endcsname{\reviewed{40.86}}
\expandafter\def\csname GW231001_140220_GSTLALMASSTWO\endcsname{\reviewed{17.71}}
\expandafter\def\csname GW231002_143916_GSTLALMASSTWO\endcsname{\reviewed{94.26}}
\expandafter\def\csname GW231004_232346_GSTLALMASSTWO\endcsname{\reviewed{94.26}}
\expandafter\def\csname GW231005_021030_GSTLALMASSTWO\endcsname{\reviewed{86.70}}
\expandafter\def\csname GW231005_091549_GSTLALMASSTWO\endcsname{\reviewed{40.86}}
\expandafter\def\csname GW231005_144455_GSTLALMASSTWO\endcsname{\reviewed{\text{--}}}
\expandafter\def\csname GW231007_134720_GSTLALMASSTWO\endcsname{\reviewed{24.75}}
\expandafter\def\csname GW231008_142521_GSTLALMASSTWO\endcsname{\reviewed{54.75}}
\expandafter\def\csname GW231013_135504_GSTLALMASSTWO\endcsname{\reviewed{\text{--}}}
\expandafter\def\csname GW231014_040532_GSTLALMASSTWO\endcsname{\reviewed{23.73}}
\expandafter\def\csname GW231018_233037_GSTLALMASSTWO\endcsname{\reviewed{9.46}}
\expandafter\def\csname GW231020_142947_GSTLALMASSTWO\endcsname{\reviewed{5.73}}
\expandafter\def\csname GW231024_023603_GSTLALMASSTWO\endcsname{\reviewed{79.75}}
\expandafter\def\csname GW231025_142306_GSTLALMASSTWO\endcsname{\reviewed{34.57}}
\expandafter\def\csname GW231026_130704_GSTLALMASSTWO\endcsname{\reviewed{48.29}}
\expandafter\def\csname GW231028_153006_GSTLALMASSTWO\endcsname{\reviewed{111.41}}
\expandafter\def\csname GW231029_111508_GSTLALMASSTWO\endcsname{\reviewed{94.26}}
\expandafter\def\csname GW231102_052214_GSTLALMASSTWO\endcsname{\reviewed{\text{--}}}
\expandafter\def\csname GW231102_071736_GSTLALMASSTWO\endcsname{\reviewed{57.08}}
\expandafter\def\csname GW231102_232433_GSTLALMASSTWO\endcsname{\reviewed{\text{--}}}
\expandafter\def\csname GW231104_133418_GSTLALMASSTWO\endcsname{\reviewed{10.29}}
\expandafter\def\csname GW231108_125142_GSTLALMASSTWO\endcsname{\reviewed{23.73}}
\expandafter\def\csname GW231110_040320_GSTLALMASSTWO\endcsname{\reviewed{15.63}}
\expandafter\def\csname GW231113_062050_GSTLALMASSTWO\endcsname{\reviewed{48.29}}
\expandafter\def\csname GW231113_112825_GSTLALMASSTWO\endcsname{\reviewed{67.47}}
\expandafter\def\csname GW231113_122623_GSTLALMASSTWO\endcsname{\reviewed{54.75}}
\expandafter\def\csname GW231113_150041_GSTLALMASSTWO\endcsname{\reviewed{67.47}}
\expandafter\def\csname GW231113_200417_GSTLALMASSTWO\endcsname{\reviewed{4.55}}
\expandafter\def\csname GW231114_043211_GSTLALMASSTWO\endcsname{\reviewed{12.16}}
\expandafter\def\csname GW231118_005626_GSTLALMASSTWO\endcsname{\reviewed{14.37}}
\expandafter\def\csname GW231118_071402_GSTLALMASSTWO\endcsname{\reviewed{57.08}}
\expandafter\def\csname GW231118_090602_GSTLALMASSTWO\endcsname{\reviewed{6.23}}
\expandafter\def\csname GW231119_075248_GSTLALMASSTWO\endcsname{\reviewed{79.75}}
\expandafter\def\csname GW231120_022103_GSTLALMASSTWO\endcsname{\reviewed{8.89}}
\expandafter\def\csname GW231123_135430_GSTLALMASSTWO\endcsname{\reviewed{160.32}}
\expandafter\def\csname GW231126_010928_GSTLALMASSTWO\endcsname{\reviewed{57.08}}
\expandafter\def\csname GW231127_061546_GSTLALMASSTWO\endcsname{\reviewed{54.75}}
\expandafter\def\csname GW231127_165300_GSTLALMASSTWO\endcsname{\reviewed{48.29}}
\expandafter\def\csname GW231129_081745_GSTLALMASSTWO\endcsname{\reviewed{57.08}}
\expandafter\def\csname GW231204_090648_GSTLALMASSTWO\endcsname{\reviewed{149.27}}
\expandafter\def\csname GW231206_010629_GSTLALMASSTWO\endcsname{\reviewed{29.25}}
\expandafter\def\csname GW231206_233134_GSTLALMASSTWO\endcsname{\reviewed{48.29}}
\expandafter\def\csname GW231206_233901_GSTLALMASSTWO\endcsname{\reviewed{40.86}}
\expandafter\def\csname GW231213_111417_GSTLALMASSTWO\endcsname{\reviewed{54.75}}
\expandafter\def\csname GW231220_173406_GSTLALMASSTWO\endcsname{\reviewed{40.86}}
\expandafter\def\csname GW231221_135041_GSTLALMASSTWO\endcsname{\reviewed{59.52}}
\expandafter\def\csname GW231223_032836_GSTLALMASSTWO\endcsname{\reviewed{67.47}}
\expandafter\def\csname GW231223_075055_GSTLALMASSTWO\endcsname{\reviewed{4.95}}
\expandafter\def\csname GW231223_202619_GSTLALMASSTWO\endcsname{\reviewed{9.66}}
\expandafter\def\csname GW231224_024321_GSTLALMASSTWO\endcsname{\reviewed{6.36}}
\expandafter\def\csname GW231226_101520_GSTLALMASSTWO\endcsname{\reviewed{34.57}}
\expandafter\def\csname GW231230_170116_GSTLALMASSTWO\endcsname{\reviewed{76.48}}
\expandafter\def\csname GW231231_120147_GSTLALMASSTWO\endcsname{\reviewed{54.75}}
\expandafter\def\csname GW231231_154016_GSTLALMASSTWO\endcsname{\reviewed{21.83}}
\expandafter\def\csname GW240104_164932_GSTLALMASSTWO\endcsname{\reviewed{40.86}}
\expandafter\def\csname GW240105_151143_GSTLALMASSTWO\endcsname{\reviewed{\text{--}}}
\expandafter\def\csname GW240107_013215_GSTLALMASSTWO\endcsname{\reviewed{40.86}}
\expandafter\def\csname GW240109_050431_GSTLALMASSTWO\endcsname{\reviewed{25.80}}

\expandafter\def\csname GW230517_044807_GSTLALMASSRATIO\endcsname{\reviewed{0.62}}
\expandafter\def\csname GW230518_125908_GSTLALMASSRATIO\endcsname{\reviewed{0.48}}
\expandafter\def\csname GW230528_145129_GSTLALMASSRATIO\endcsname{\reviewed{1.13}}
\expandafter\def\csname GW230529_181500_GSTLALMASSRATIO\endcsname{\reviewed{0.50}}
\expandafter\def\csname GW230531_141100_GSTLALMASSRATIO\endcsname{\reviewed{\text{--}}}
\expandafter\def\csname GW230601_224134_GSTLALMASSRATIO\endcsname{\reviewed{0.69}}
\expandafter\def\csname GW230603_174756_GSTLALMASSRATIO\endcsname{\reviewed{\text{--}}}
\expandafter\def\csname GW230605_065343_GSTLALMASSRATIO\endcsname{\reviewed{0.51}}
\expandafter\def\csname GW230606_004305_GSTLALMASSRATIO\endcsname{\reviewed{0.88}}
\expandafter\def\csname GW230606_024545_GSTLALMASSRATIO\endcsname{\reviewed{0.53}}
\expandafter\def\csname GW230606_065320_GSTLALMASSRATIO\endcsname{\reviewed{0.85}}
\expandafter\def\csname GW230608_205047_GSTLALMASSRATIO\endcsname{\reviewed{0.53}}
\expandafter\def\csname GW230609_010824_GSTLALMASSRATIO\endcsname{\reviewed{0.45}}
\expandafter\def\csname GW230609_064958_GSTLALMASSRATIO\endcsname{\reviewed{1.13}}
\expandafter\def\csname GW230610_061439_GSTLALMASSRATIO\endcsname{\reviewed{0.84}}
\expandafter\def\csname GW230615_160825_GSTLALMASSRATIO\endcsname{\reviewed{0.88}}
\expandafter\def\csname GW230618_102550_GSTLALMASSRATIO\endcsname{\reviewed{0.49}}
\expandafter\def\csname GW230624_113103_GSTLALMASSRATIO\endcsname{\reviewed{0.61}}
\expandafter\def\csname GW230624_214944_GSTLALMASSRATIO\endcsname{\reviewed{0.24}}
\expandafter\def\csname GW230625_211655_GSTLALMASSRATIO\endcsname{\reviewed{1.04}}
\expandafter\def\csname GW230627_015337_GSTLALMASSRATIO\endcsname{\reviewed{0.27}}
\expandafter\def\csname GW230628_231200_GSTLALMASSRATIO\endcsname{\reviewed{0.96}}
\expandafter\def\csname GW230630_070659_GSTLALMASSRATIO\endcsname{\reviewed{0.56}}
\expandafter\def\csname GW230630_125806_GSTLALMASSRATIO\endcsname{\reviewed{0.75}}
\expandafter\def\csname GW230630_234532_GSTLALMASSRATIO\endcsname{\reviewed{0.57}}
\expandafter\def\csname GW230702_162025_GSTLALMASSRATIO\endcsname{\reviewed{0.69}}
\expandafter\def\csname GW230702_185453_GSTLALMASSRATIO\endcsname{\reviewed{0.23}}
\expandafter\def\csname GW230704_021211_GSTLALMASSRATIO\endcsname{\reviewed{0.75}}
\expandafter\def\csname GW230704_212616_GSTLALMASSRATIO\endcsname{\reviewed{0.88}}
\expandafter\def\csname GW230706_104333_GSTLALMASSRATIO\endcsname{\reviewed{0.72}}
\expandafter\def\csname GW230707_124047_GSTLALMASSRATIO\endcsname{\reviewed{0.88}}
\expandafter\def\csname GW230708_053705_GSTLALMASSRATIO\endcsname{\reviewed{0.88}}
\expandafter\def\csname GW230708_071859_GSTLALMASSRATIO\endcsname{\reviewed{0.81}}
\expandafter\def\csname GW230708_230935_GSTLALMASSRATIO\endcsname{\reviewed{0.53}}
\expandafter\def\csname GW230709_063445_GSTLALMASSRATIO\endcsname{\reviewed{0.88}}
\expandafter\def\csname GW230709_122727_GSTLALMASSRATIO\endcsname{\reviewed{0.75}}
\expandafter\def\csname GW230712_090405_GSTLALMASSRATIO\endcsname{\reviewed{0.66}}
\expandafter\def\csname GW230717_102139_GSTLALMASSRATIO\endcsname{\reviewed{1.04}}
\expandafter\def\csname GW230721_222634_GSTLALMASSRATIO\endcsname{\reviewed{\text{--}}}
\expandafter\def\csname GW230723_084820_GSTLALMASSRATIO\endcsname{\reviewed{\text{--}}}
\expandafter\def\csname GW230723_101834_GSTLALMASSRATIO\endcsname{\reviewed{1.00}}
\expandafter\def\csname GW230726_002940_GSTLALMASSRATIO\endcsname{\reviewed{0.96}}
\expandafter\def\csname GW230728_083628_GSTLALMASSRATIO\endcsname{\reviewed{1.16}}
\expandafter\def\csname GW230729_082317_GSTLALMASSRATIO\endcsname{\reviewed{0.22}}
\expandafter\def\csname GW230731_215307_GSTLALMASSRATIO\endcsname{\reviewed{0.44}}
\expandafter\def\csname GW230803_033412_GSTLALMASSRATIO\endcsname{\reviewed{0.38}}
\expandafter\def\csname GW230805_034249_GSTLALMASSRATIO\endcsname{\reviewed{0.58}}
\expandafter\def\csname GW230806_204041_GSTLALMASSRATIO\endcsname{\reviewed{1.13}}
\expandafter\def\csname GW230807_205045_GSTLALMASSRATIO\endcsname{\reviewed{1.00}}
\expandafter\def\csname GW230811_032116_GSTLALMASSRATIO\endcsname{\reviewed{1.04}}
\expandafter\def\csname GW230814_061920_GSTLALMASSRATIO\endcsname{\reviewed{0.88}}
\expandafter\def\csname GW230814_230901_GSTLALMASSRATIO\endcsname{\reviewed{1.13}}
\expandafter\def\csname GW230817_212349_GSTLALMASSRATIO\endcsname{\reviewed{0.45}}
\expandafter\def\csname GW230819_171910_GSTLALMASSRATIO\endcsname{\reviewed{1.04}}
\expandafter\def\csname GW230820_212515_GSTLALMASSRATIO\endcsname{\reviewed{0.20}}
\expandafter\def\csname GW230822_230337_GSTLALMASSRATIO\endcsname{\reviewed{1.13}}
\expandafter\def\csname GW230823_142524_GSTLALMASSRATIO\endcsname{\reviewed{\text{--}}}
\expandafter\def\csname GW230824_033047_GSTLALMASSRATIO\endcsname{\reviewed{1.04}}
\expandafter\def\csname GW230824_135331_GSTLALMASSRATIO\endcsname{\reviewed{\text{--}}}
\expandafter\def\csname GW230825_041334_GSTLALMASSRATIO\endcsname{\reviewed{1.04}}
\expandafter\def\csname GW230830_064744_GSTLALMASSRATIO\endcsname{\reviewed{0.53}}
\expandafter\def\csname GW230831_015414_GSTLALMASSRATIO\endcsname{\reviewed{1.13}}
\expandafter\def\csname GW230831_134621_GSTLALMASSRATIO\endcsname{\reviewed{1.09}}
\expandafter\def\csname GW230902_122814_GSTLALMASSRATIO\endcsname{\reviewed{\text{--}}}
\expandafter\def\csname GW230902_150325_GSTLALMASSRATIO\endcsname{\reviewed{1.04}}
\expandafter\def\csname GW230902_172430_GSTLALMASSRATIO\endcsname{\reviewed{0.29}}
\expandafter\def\csname GW230902_224555_GSTLALMASSRATIO\endcsname{\reviewed{0.63}}
\expandafter\def\csname GW230904_051013_GSTLALMASSRATIO\endcsname{\reviewed{0.98}}
\expandafter\def\csname GW230904_152545_GSTLALMASSRATIO\endcsname{\reviewed{\text{--}}}
\expandafter\def\csname GW230911_195324_GSTLALMASSRATIO\endcsname{\reviewed{0.96}}
\expandafter\def\csname GW230914_111401_GSTLALMASSRATIO\endcsname{\reviewed{0.96}}
\expandafter\def\csname GW230919_215712_GSTLALMASSRATIO\endcsname{\reviewed{0.81}}
\expandafter\def\csname GW230920_064709_GSTLALMASSRATIO\endcsname{\reviewed{0.06}}
\expandafter\def\csname GW230920_071124_GSTLALMASSRATIO\endcsname{\reviewed{0.96}}
\expandafter\def\csname GW230922_020344_GSTLALMASSRATIO\endcsname{\reviewed{0.81}}
\expandafter\def\csname GW230922_040658_GSTLALMASSRATIO\endcsname{\reviewed{0.36}}
\expandafter\def\csname GW230924_124453_GSTLALMASSRATIO\endcsname{\reviewed{0.88}}
\expandafter\def\csname GW230925_143957_GSTLALMASSRATIO\endcsname{\reviewed{\text{--}}}
\expandafter\def\csname GW230927_043729_GSTLALMASSRATIO\endcsname{\reviewed{1.04}}
\expandafter\def\csname GW230927_153832_GSTLALMASSRATIO\endcsname{\reviewed{0.92}}
\expandafter\def\csname GW230928_215827_GSTLALMASSRATIO\endcsname{\reviewed{0.96}}
\expandafter\def\csname GW230930_110730_GSTLALMASSRATIO\endcsname{\reviewed{0.75}}
\expandafter\def\csname GW231001_140220_GSTLALMASSRATIO\endcsname{\reviewed{0.11}}
\expandafter\def\csname GW231002_143916_GSTLALMASSRATIO\endcsname{\reviewed{0.96}}
\expandafter\def\csname GW231004_232346_GSTLALMASSRATIO\endcsname{\reviewed{1.04}}
\expandafter\def\csname GW231005_021030_GSTLALMASSRATIO\endcsname{\reviewed{0.44}}
\expandafter\def\csname GW231005_091549_GSTLALMASSRATIO\endcsname{\reviewed{1.13}}
\expandafter\def\csname GW231005_144455_GSTLALMASSRATIO\endcsname{\reviewed{\text{--}}}
\expandafter\def\csname GW231007_134720_GSTLALMASSRATIO\endcsname{\reviewed{0.42}}
\expandafter\def\csname GW231008_142521_GSTLALMASSRATIO\endcsname{\reviewed{1.13}}
\expandafter\def\csname GW231013_135504_GSTLALMASSRATIO\endcsname{\reviewed{\text{--}}}
\expandafter\def\csname GW231014_040532_GSTLALMASSRATIO\endcsname{\reviewed{0.92}}
\expandafter\def\csname GW231018_233037_GSTLALMASSRATIO\endcsname{\reviewed{0.66}}
\expandafter\def\csname GW231020_142947_GSTLALMASSRATIO\endcsname{\reviewed{0.22}}
\expandafter\def\csname GW231024_023603_GSTLALMASSRATIO\endcsname{\reviewed{0.69}}
\expandafter\def\csname GW231025_142306_GSTLALMASSRATIO\endcsname{\reviewed{0.38}}
\expandafter\def\csname GW231026_130704_GSTLALMASSRATIO\endcsname{\reviewed{0.81}}
\expandafter\def\csname GW231028_153006_GSTLALMASSRATIO\endcsname{\reviewed{0.75}}
\expandafter\def\csname GW231029_111508_GSTLALMASSRATIO\endcsname{\reviewed{0.81}}
\expandafter\def\csname GW231102_052214_GSTLALMASSRATIO\endcsname{\reviewed{\text{--}}}
\expandafter\def\csname GW231102_071736_GSTLALMASSRATIO\endcsname{\reviewed{0.58}}
\expandafter\def\csname GW231102_232433_GSTLALMASSRATIO\endcsname{\reviewed{\text{--}}}
\expandafter\def\csname GW231104_133418_GSTLALMASSRATIO\endcsname{\reviewed{0.61}}
\expandafter\def\csname GW231108_125142_GSTLALMASSRATIO\endcsname{\reviewed{0.72}}
\expandafter\def\csname GW231110_040320_GSTLALMASSRATIO\endcsname{\reviewed{0.56}}
\expandafter\def\csname GW231113_062050_GSTLALMASSRATIO\endcsname{\reviewed{0.63}}
\expandafter\def\csname GW231113_112825_GSTLALMASSRATIO\endcsname{\reviewed{1.00}}
\expandafter\def\csname GW231113_122623_GSTLALMASSRATIO\endcsname{\reviewed{0.96}}
\expandafter\def\csname GW231113_150041_GSTLALMASSRATIO\endcsname{\reviewed{0.96}}
\expandafter\def\csname GW231113_200417_GSTLALMASSRATIO\endcsname{\reviewed{0.13}}
\expandafter\def\csname GW231114_043211_GSTLALMASSRATIO\endcsname{\reviewed{0.51}}
\expandafter\def\csname GW231118_005626_GSTLALMASSRATIO\endcsname{\reviewed{0.51}}
\expandafter\def\csname GW231118_071402_GSTLALMASSRATIO\endcsname{\reviewed{0.96}}
\expandafter\def\csname GW231118_090602_GSTLALMASSRATIO\endcsname{\reviewed{0.24}}
\expandafter\def\csname GW231119_075248_GSTLALMASSRATIO\endcsname{\reviewed{1.13}}
\expandafter\def\csname GW231120_022103_GSTLALMASSRATIO\endcsname{\reviewed{0.73}}
\expandafter\def\csname GW231123_135430_GSTLALMASSRATIO\endcsname{\reviewed{0.73}}
\expandafter\def\csname GW231126_010928_GSTLALMASSRATIO\endcsname{\reviewed{1.04}}
\expandafter\def\csname GW231127_061546_GSTLALMASSRATIO\endcsname{\reviewed{0.81}}
\expandafter\def\csname GW231127_165300_GSTLALMASSRATIO\endcsname{\reviewed{0.63}}
\expandafter\def\csname GW231129_081745_GSTLALMASSRATIO\endcsname{\reviewed{0.96}}
\expandafter\def\csname GW231204_090648_GSTLALMASSRATIO\endcsname{\reviewed{0.78}}
\expandafter\def\csname GW231206_010629_GSTLALMASSRATIO\endcsname{\reviewed{0.30}}
\expandafter\def\csname GW231206_233134_GSTLALMASSRATIO\endcsname{\reviewed{1.04}}
\expandafter\def\csname GW231206_233901_GSTLALMASSRATIO\endcsname{\reviewed{0.96}}
\expandafter\def\csname GW231213_111417_GSTLALMASSRATIO\endcsname{\reviewed{1.13}}
\expandafter\def\csname GW231220_173406_GSTLALMASSRATIO\endcsname{\reviewed{0.49}}
\expandafter\def\csname GW231221_135041_GSTLALMASSRATIO\endcsname{\reviewed{0.88}}
\expandafter\def\csname GW231223_032836_GSTLALMASSRATIO\endcsname{\reviewed{1.04}}
\expandafter\def\csname GW231223_075055_GSTLALMASSRATIO\endcsname{\reviewed{0.19}}
\expandafter\def\csname GW231223_202619_GSTLALMASSRATIO\endcsname{\reviewed{0.73}}
\expandafter\def\csname GW231224_024321_GSTLALMASSRATIO\endcsname{\reviewed{0.41}}
\expandafter\def\csname GW231226_101520_GSTLALMASSRATIO\endcsname{\reviewed{0.63}}
\expandafter\def\csname GW231230_170116_GSTLALMASSRATIO\endcsname{\reviewed{1.00}}
\expandafter\def\csname GW231231_120147_GSTLALMASSRATIO\endcsname{\reviewed{1.13}}
\expandafter\def\csname GW231231_154016_GSTLALMASSRATIO\endcsname{\reviewed{0.78}}
\expandafter\def\csname GW240104_164932_GSTLALMASSRATIO\endcsname{\reviewed{0.75}}
\expandafter\def\csname GW240105_151143_GSTLALMASSRATIO\endcsname{\reviewed{\text{--}}}
\expandafter\def\csname GW240107_013215_GSTLALMASSRATIO\endcsname{\reviewed{0.45}}
\expandafter\def\csname GW240109_050431_GSTLALMASSRATIO\endcsname{\reviewed{0.78}}

\expandafter\def\csname GW230517_044807_GSTLALCHIRPMASS\endcsname{\reviewed{133.32}}
\expandafter\def\csname GW230518_125908_GSTLALCHIRPMASS\endcsname{\reviewed{2.93}}
\expandafter\def\csname GW230528_145129_GSTLALCHIRPMASS\endcsname{\reviewed{122.00}}
\expandafter\def\csname GW230529_181500_GSTLALCHIRPMASS\endcsname{\reviewed{2.03}}
\expandafter\def\csname GW230531_141100_GSTLALCHIRPMASS\endcsname{\reviewed{\text{--}}}
\expandafter\def\csname GW230601_224134_GSTLALCHIRPMASS\endcsname{\reviewed{83.49}}
\expandafter\def\csname GW230603_174756_GSTLALCHIRPMASS\endcsname{\reviewed{\text{--}}}
\expandafter\def\csname GW230605_065343_GSTLALCHIRPMASS\endcsname{\reviewed{14.63}}
\expandafter\def\csname GW230606_004305_GSTLALCHIRPMASS\endcsname{\reviewed{37.86}}
\expandafter\def\csname GW230606_024545_GSTLALCHIRPMASS\endcsname{\reviewed{34.50}}
\expandafter\def\csname GW230606_065320_GSTLALCHIRPMASS\endcsname{\reviewed{141.18}}
\expandafter\def\csname GW230608_205047_GSTLALCHIRPMASS\endcsname{\reviewed{48.20}}
\expandafter\def\csname GW230609_010824_GSTLALCHIRPMASS\endcsname{\reviewed{44.08}}
\expandafter\def\csname GW230609_064958_GSTLALCHIRPMASS\endcsname{\reviewed{37.86}}
\expandafter\def\csname GW230610_061439_GSTLALCHIRPMASS\endcsname{\reviewed{218.50}}
\expandafter\def\csname GW230615_160825_GSTLALCHIRPMASS\endcsname{\reviewed{150.36}}
\expandafter\def\csname GW230618_102550_GSTLALCHIRPMASS\endcsname{\reviewed{70.02}}
\expandafter\def\csname GW230624_113103_GSTLALCHIRPMASS\endcsname{\reviewed{24.27}}
\expandafter\def\csname GW230624_214944_GSTLALCHIRPMASS\endcsname{\reviewed{14.72}}
\expandafter\def\csname GW230625_211655_GSTLALCHIRPMASS\endcsname{\reviewed{48.66}}
\expandafter\def\csname GW230627_015337_GSTLALCHIRPMASS\endcsname{\reviewed{6.43}}
\expandafter\def\csname GW230628_231200_GSTLALCHIRPMASS\endcsname{\reviewed{36.32}}
\expandafter\def\csname GW230630_070659_GSTLALCHIRPMASS\endcsname{\reviewed{251.67}}
\expandafter\def\csname GW230630_125806_GSTLALCHIRPMASS\endcsname{\reviewed{67.84}}
\expandafter\def\csname GW230630_234532_GSTLALCHIRPMASS\endcsname{\reviewed{8.61}}
\expandafter\def\csname GW230702_162025_GSTLALCHIRPMASS\endcsname{\reviewed{116.64}}
\expandafter\def\csname GW230702_185453_GSTLALCHIRPMASS\endcsname{\reviewed{30.50}}
\expandafter\def\csname GW230704_021211_GSTLALCHIRPMASS\endcsname{\reviewed{30.66}}
\expandafter\def\csname GW230704_212616_GSTLALCHIRPMASS\endcsname{\reviewed{144.20}}
\expandafter\def\csname GW230706_104333_GSTLALCHIRPMASS\endcsname{\reviewed{16.03}}
\expandafter\def\csname GW230707_124047_GSTLALCHIRPMASS\endcsname{\reviewed{62.51}}
\expandafter\def\csname GW230708_053705_GSTLALCHIRPMASS\endcsname{\reviewed{32.03}}
\expandafter\def\csname GW230708_071859_GSTLALCHIRPMASS\endcsname{\reviewed{46.62}}
\expandafter\def\csname GW230708_230935_GSTLALCHIRPMASS\endcsname{\reviewed{67.33}}
\expandafter\def\csname GW230709_063445_GSTLALCHIRPMASS\endcsname{\reviewed{62.51}}
\expandafter\def\csname GW230709_122727_GSTLALCHIRPMASS\endcsname{\reviewed{57.40}}
\expandafter\def\csname GW230712_090405_GSTLALCHIRPMASS\endcsname{\reviewed{19.73}}
\expandafter\def\csname GW230717_102139_GSTLALCHIRPMASS\endcsname{\reviewed{30.73}}
\expandafter\def\csname GW230721_222634_GSTLALCHIRPMASS\endcsname{\reviewed{\text{--}}}
\expandafter\def\csname GW230723_084820_GSTLALCHIRPMASS\endcsname{\reviewed{\text{--}}}
\expandafter\def\csname GW230723_101834_GSTLALCHIRPMASS\endcsname{\reviewed{14.79}}
\expandafter\def\csname GW230726_002940_GSTLALCHIRPMASS\endcsname{\reviewed{36.32}}
\expandafter\def\csname GW230728_083628_GSTLALCHIRPMASS\endcsname{\reviewed{136.84}}
\expandafter\def\csname GW230729_082317_GSTLALCHIRPMASS\endcsname{\reviewed{10.93}}
\expandafter\def\csname GW230731_215307_GSTLALCHIRPMASS\endcsname{\reviewed{9.48}}
\expandafter\def\csname GW230803_033412_GSTLALCHIRPMASS\endcsname{\reviewed{40.27}}
\expandafter\def\csname GW230805_034249_GSTLALCHIRPMASS\endcsname{\reviewed{33.17}}
\expandafter\def\csname GW230806_204041_GSTLALCHIRPMASS\endcsname{\reviewed{73.89}}
\expandafter\def\csname GW230807_205045_GSTLALCHIRPMASS\endcsname{\reviewed{93.02}}
\expandafter\def\csname GW230811_032116_GSTLALCHIRPMASS\endcsname{\reviewed{34.83}}
\expandafter\def\csname GW230814_061920_GSTLALCHIRPMASS\endcsname{\reviewed{87.33}}
\expandafter\def\csname GW230814_230901_GSTLALCHIRPMASS\endcsname{\reviewed{28.25}}
\expandafter\def\csname GW230817_212349_GSTLALCHIRPMASS\endcsname{\reviewed{37.29}}
\expandafter\def\csname GW230819_171910_GSTLALCHIRPMASS\endcsname{\reviewed{80.36}}
\expandafter\def\csname GW230820_212515_GSTLALCHIRPMASS\endcsname{\reviewed{38.77}}
\expandafter\def\csname GW230822_230337_GSTLALCHIRPMASS\endcsname{\reviewed{73.89}}
\expandafter\def\csname GW230823_142524_GSTLALCHIRPMASS\endcsname{\reviewed{\text{--}}}
\expandafter\def\csname GW230824_033047_GSTLALCHIRPMASS\endcsname{\reviewed{67.98}}
\expandafter\def\csname GW230824_135331_GSTLALCHIRPMASS\endcsname{\reviewed{\text{--}}}
\expandafter\def\csname GW230825_041334_GSTLALCHIRPMASS\endcsname{\reviewed{57.52}}
\expandafter\def\csname GW230830_064744_GSTLALCHIRPMASS\endcsname{\reviewed{34.50}}
\expandafter\def\csname GW230831_015414_GSTLALCHIRPMASS\endcsname{\reviewed{55.14}}
\expandafter\def\csname GW230831_134621_GSTLALCHIRPMASS\endcsname{\reviewed{10.15}}
\expandafter\def\csname GW230902_122814_GSTLALCHIRPMASS\endcsname{\reviewed{\text{--}}}
\expandafter\def\csname GW230902_150325_GSTLALCHIRPMASS\endcsname{\reviewed{156.83}}
\expandafter\def\csname GW230902_172430_GSTLALCHIRPMASS\endcsname{\reviewed{10.64}}
\expandafter\def\csname GW230902_224555_GSTLALCHIRPMASS\endcsname{\reviewed{62.21}}
\expandafter\def\csname GW230904_051013_GSTLALCHIRPMASS\endcsname{\reviewed{9.05}}
\expandafter\def\csname GW230904_152545_GSTLALCHIRPMASS\endcsname{\reviewed{\text{--}}}
\expandafter\def\csname GW230911_195324_GSTLALCHIRPMASS\endcsname{\reviewed{30.73}}
\expandafter\def\csname GW230914_111401_GSTLALCHIRPMASS\endcsname{\reviewed{70.89}}
\expandafter\def\csname GW230919_215712_GSTLALCHIRPMASS\endcsname{\reviewed{27.08}}
\expandafter\def\csname GW230920_064709_GSTLALCHIRPMASS\endcsname{\reviewed{4.35}}
\expandafter\def\csname GW230920_071124_GSTLALCHIRPMASS\endcsname{\reviewed{36.32}}
\expandafter\def\csname GW230922_020344_GSTLALCHIRPMASS\endcsname{\reviewed{39.45}}
\expandafter\def\csname GW230922_040658_GSTLALCHIRPMASS\endcsname{\reviewed{87.91}}
\expandafter\def\csname GW230924_124453_GSTLALCHIRPMASS\endcsname{\reviewed{32.03}}
\expandafter\def\csname GW230925_143957_GSTLALCHIRPMASS\endcsname{\reviewed{\text{--}}}
\expandafter\def\csname GW230927_043729_GSTLALCHIRPMASS\endcsname{\reviewed{41.17}}
\expandafter\def\csname GW230927_153832_GSTLALCHIRPMASS\endcsname{\reviewed{19.81}}
\expandafter\def\csname GW230928_215827_GSTLALCHIRPMASS\endcsname{\reviewed{67.98}}
\expandafter\def\csname GW230930_110730_GSTLALCHIRPMASS\endcsname{\reviewed{41.09}}
\expandafter\def\csname GW231001_140220_GSTLALCHIRPMASS\endcsname{\reviewed{42.08}}
\expandafter\def\csname GW231002_143916_GSTLALCHIRPMASS\endcsname{\reviewed{83.78}}
\expandafter\def\csname GW231004_232346_GSTLALCHIRPMASS\endcsname{\reviewed{80.36}}
\expandafter\def\csname GW231005_021030_GSTLALCHIRPMASS\endcsname{\reviewed{111.62}}
\expandafter\def\csname GW231005_091549_GSTLALCHIRPMASS\endcsname{\reviewed{33.40}}
\expandafter\def\csname GW231005_144455_GSTLALCHIRPMASS\endcsname{\reviewed{\text{--}}}
\expandafter\def\csname GW231007_134720_GSTLALCHIRPMASS\endcsname{\reviewed{32.79}}
\expandafter\def\csname GW231008_142521_GSTLALCHIRPMASS\endcsname{\reviewed{44.75}}
\expandafter\def\csname GW231013_135504_GSTLALCHIRPMASS\endcsname{\reviewed{\text{--}}}
\expandafter\def\csname GW231014_040532_GSTLALCHIRPMASS\endcsname{\reviewed{21.54}}
\expandafter\def\csname GW231018_233037_GSTLALCHIRPMASS\endcsname{\reviewed{10.11}}
\expandafter\def\csname GW231020_142947_GSTLALCHIRPMASS\endcsname{\reviewed{10.05}}
\expandafter\def\csname GW231024_023603_GSTLALCHIRPMASS\endcsname{\reviewed{83.49}}
\expandafter\def\csname GW231025_142306_GSTLALCHIRPMASS\endcsname{\reviewed{47.59}}
\expandafter\def\csname GW231026_130704_GSTLALCHIRPMASS\endcsname{\reviewed{46.62}}
\expandafter\def\csname GW231028_153006_GSTLALCHIRPMASS\endcsname{\reviewed{112.02}}
\expandafter\def\csname GW231029_111508_GSTLALCHIRPMASS\endcsname{\reviewed{90.99}}
\expandafter\def\csname GW231102_052214_GSTLALCHIRPMASS\endcsname{\reviewed{\text{--}}}
\expandafter\def\csname GW231102_071736_GSTLALCHIRPMASS\endcsname{\reviewed{64.73}}
\expandafter\def\csname GW231102_232433_GSTLALCHIRPMASS\endcsname{\reviewed{\text{--}}}
\expandafter\def\csname GW231104_133418_GSTLALCHIRPMASS\endcsname{\reviewed{11.44}}
\expandafter\def\csname GW231108_125142_GSTLALCHIRPMASS\endcsname{\reviewed{24.35}}
\expandafter\def\csname GW231110_040320_GSTLALCHIRPMASS\endcsname{\reviewed{18.07}}
\expandafter\def\csname GW231113_062050_GSTLALCHIRPMASS\endcsname{\reviewed{52.63}}
\expandafter\def\csname GW231113_112825_GSTLALCHIRPMASS\endcsname{\reviewed{58.74}}
\expandafter\def\csname GW231113_122623_GSTLALCHIRPMASS\endcsname{\reviewed{48.66}}
\expandafter\def\csname GW231113_150041_GSTLALCHIRPMASS\endcsname{\reviewed{59.97}}
\expandafter\def\csname GW231113_200417_GSTLALCHIRPMASS\endcsname{\reviewed{9.91}}
\expandafter\def\csname GW231114_043211_GSTLALCHIRPMASS\endcsname{\reviewed{14.63}}
\expandafter\def\csname GW231118_005626_GSTLALCHIRPMASS\endcsname{\reviewed{17.29}}
\expandafter\def\csname GW231118_071402_GSTLALCHIRPMASS\endcsname{\reviewed{50.74}}
\expandafter\def\csname GW231118_090602_GSTLALCHIRPMASS\endcsname{\reviewed{10.53}}
\expandafter\def\csname GW231119_075248_GSTLALCHIRPMASS\endcsname{\reviewed{65.18}}
\expandafter\def\csname GW231120_022103_GSTLALCHIRPMASS\endcsname{\reviewed{9.03}}
\expandafter\def\csname GW231123_135430_GSTLALCHIRPMASS\endcsname{\reviewed{163.08}}
\expandafter\def\csname GW231126_010928_GSTLALCHIRPMASS\endcsname{\reviewed{48.66}}
\expandafter\def\csname GW231127_061546_GSTLALCHIRPMASS\endcsname{\reviewed{52.85}}
\expandafter\def\csname GW231127_165300_GSTLALCHIRPMASS\endcsname{\reviewed{52.63}}
\expandafter\def\csname GW231129_081745_GSTLALCHIRPMASS\endcsname{\reviewed{50.74}}
\expandafter\def\csname GW231204_090648_GSTLALCHIRPMASS\endcsname{\reviewed{147.08}}
\expandafter\def\csname GW231206_010629_GSTLALCHIRPMASS\endcsname{\reviewed{45.08}}
\expandafter\def\csname GW231206_233134_GSTLALCHIRPMASS\endcsname{\reviewed{41.17}}
\expandafter\def\csname GW231206_233901_GSTLALCHIRPMASS\endcsname{\reviewed{36.32}}
\expandafter\def\csname GW231213_111417_GSTLALCHIRPMASS\endcsname{\reviewed{44.75}}
\expandafter\def\csname GW231220_173406_GSTLALCHIRPMASS\endcsname{\reviewed{50.12}}
\expandafter\def\csname GW231221_135041_GSTLALCHIRPMASS\endcsname{\reviewed{55.14}}
\expandafter\def\csname GW231223_032836_GSTLALCHIRPMASS\endcsname{\reviewed{57.52}}
\expandafter\def\csname GW231223_075055_GSTLALCHIRPMASS\endcsname{\reviewed{9.25}}
\expandafter\def\csname GW231223_202619_GSTLALCHIRPMASS\endcsname{\reviewed{9.82}}
\expandafter\def\csname GW231224_024321_GSTLALCHIRPMASS\endcsname{\reviewed{8.51}}
\expandafter\def\csname GW231226_101520_GSTLALCHIRPMASS\endcsname{\reviewed{37.67}}
\expandafter\def\csname GW231230_170116_GSTLALCHIRPMASS\endcsname{\reviewed{66.58}}
\expandafter\def\csname GW231231_120147_GSTLALCHIRPMASS\endcsname{\reviewed{44.75}}
\expandafter\def\csname GW231231_154016_GSTLALCHIRPMASS\endcsname{\reviewed{21.51}}
\expandafter\def\csname GW240104_164932_GSTLALCHIRPMASS\endcsname{\reviewed{41.09}}
\expandafter\def\csname GW240105_151143_GSTLALCHIRPMASS\endcsname{\reviewed{\text{--}}}
\expandafter\def\csname GW240107_013215_GSTLALCHIRPMASS\endcsname{\reviewed{52.10}}
\expandafter\def\csname GW240109_050431_GSTLALCHIRPMASS\endcsname{\reviewed{25.42}}

\expandafter\def\csname GW230517_044807_MBTAMASSONE\endcsname{\reviewed{\text{--}}}
\expandafter\def\csname GW230518_125908_MBTAMASSONE\endcsname{\reviewed{4.56}}
\expandafter\def\csname GW230528_145129_MBTAMASSONE\endcsname{\reviewed{\text{--}}}
\expandafter\def\csname GW230529_181500_MBTAMASSONE\endcsname{\reviewed{5.71}}
\expandafter\def\csname GW230531_141100_MBTAMASSONE\endcsname{\reviewed{\text{--}}}
\expandafter\def\csname GW230601_224134_MBTAMASSONE\endcsname{\reviewed{99.79}}
\expandafter\def\csname GW230603_174756_MBTAMASSONE\endcsname{\reviewed{38.89}}
\expandafter\def\csname GW230605_065343_MBTAMASSONE\endcsname{\reviewed{28.81}}
\expandafter\def\csname GW230606_004305_MBTAMASSONE\endcsname{\reviewed{47.36}}
\expandafter\def\csname GW230606_024545_MBTAMASSONE\endcsname{\reviewed{\text{--}}}
\expandafter\def\csname GW230606_065320_MBTAMASSONE\endcsname{\reviewed{\text{--}}}
\expandafter\def\csname GW230608_205047_MBTAMASSONE\endcsname{\reviewed{86.10}}
\expandafter\def\csname GW230609_010824_MBTAMASSONE\endcsname{\reviewed{81.11}}
\expandafter\def\csname GW230609_064958_MBTAMASSONE\endcsname{\reviewed{47.36}}
\expandafter\def\csname GW230610_061439_MBTAMASSONE\endcsname{\reviewed{\text{--}}}
\expandafter\def\csname GW230615_160825_MBTAMASSONE\endcsname{\reviewed{\text{--}}}
\expandafter\def\csname GW230618_102550_MBTAMASSONE\endcsname{\reviewed{\text{--}}}
\expandafter\def\csname GW230624_113103_MBTAMASSONE\endcsname{\reviewed{34.70}}
\expandafter\def\csname GW230624_214944_MBTAMASSONE\endcsname{\reviewed{\text{--}}}
\expandafter\def\csname GW230625_211655_MBTAMASSONE\endcsname{\reviewed{62.62}}
\expandafter\def\csname GW230627_015337_MBTAMASSONE\endcsname{\reviewed{9.28}}
\expandafter\def\csname GW230628_231200_MBTAMASSONE\endcsname{\reviewed{47.91}}
\expandafter\def\csname GW230630_070659_MBTAMASSONE\endcsname{\reviewed{\text{--}}}
\expandafter\def\csname GW230630_125806_MBTAMASSONE\endcsname{\reviewed{90.68}}
\expandafter\def\csname GW230630_234532_MBTAMASSONE\endcsname{\reviewed{14.11}}
\expandafter\def\csname GW230702_162025_MBTAMASSONE\endcsname{\reviewed{191.10}}
\expandafter\def\csname GW230702_185453_MBTAMASSONE\endcsname{\reviewed{88.55}}
\expandafter\def\csname GW230704_021211_MBTAMASSONE\endcsname{\reviewed{48.31}}
\expandafter\def\csname GW230704_212616_MBTAMASSONE\endcsname{\reviewed{187.58}}
\expandafter\def\csname GW230706_104333_MBTAMASSONE\endcsname{\reviewed{\text{--}}}
\expandafter\def\csname GW230707_124047_MBTAMASSONE\endcsname{\reviewed{86.10}}
\expandafter\def\csname GW230708_053705_MBTAMASSONE\endcsname{\reviewed{51.82}}
\expandafter\def\csname GW230708_071859_MBTAMASSONE\endcsname{\reviewed{63.85}}
\expandafter\def\csname GW230708_230935_MBTAMASSONE\endcsname{\reviewed{109.72}}
\expandafter\def\csname GW230709_063445_MBTAMASSONE\endcsname{\reviewed{86.10}}
\expandafter\def\csname GW230709_122727_MBTAMASSONE\endcsname{\reviewed{69.14}}
\expandafter\def\csname GW230712_090405_MBTAMASSONE\endcsname{\reviewed{\text{--}}}
\expandafter\def\csname GW230717_102139_MBTAMASSONE\endcsname{\reviewed{38.52}}
\expandafter\def\csname GW230721_222634_MBTAMASSONE\endcsname{\reviewed{187.58}}
\expandafter\def\csname GW230723_084820_MBTAMASSONE\endcsname{\reviewed{\text{--}}}
\expandafter\def\csname GW230723_101834_MBTAMASSONE\endcsname{\reviewed{20.49}}
\expandafter\def\csname GW230726_002940_MBTAMASSONE\endcsname{\reviewed{\text{--}}}
\expandafter\def\csname GW230728_083628_MBTAMASSONE\endcsname{\reviewed{\text{--}}}
\expandafter\def\csname GW230729_082317_MBTAMASSONE\endcsname{\reviewed{\text{--}}}
\expandafter\def\csname GW230731_215307_MBTAMASSONE\endcsname{\reviewed{17.47}}
\expandafter\def\csname GW230803_033412_MBTAMASSONE\endcsname{\reviewed{73.29}}
\expandafter\def\csname GW230805_034249_MBTAMASSONE\endcsname{\reviewed{48.31}}
\expandafter\def\csname GW230806_204041_MBTAMASSONE\endcsname{\reviewed{90.68}}
\expandafter\def\csname GW230807_205045_MBTAMASSONE\endcsname{\reviewed{\text{--}}}
\expandafter\def\csname GW230811_032116_MBTAMASSONE\endcsname{\reviewed{48.31}}
\expandafter\def\csname GW230814_061920_MBTAMASSONE\endcsname{\reviewed{135.56}}
\expandafter\def\csname GW230814_230901_MBTAMASSONE\endcsname{\reviewed{\text{--}}}
\expandafter\def\csname GW230817_212349_MBTAMASSONE\endcsname{\reviewed{51.83}}
\expandafter\def\csname GW230819_171910_MBTAMASSONE\endcsname{\reviewed{\text{--}}}
\expandafter\def\csname GW230820_212515_MBTAMASSONE\endcsname{\reviewed{109.41}}
\expandafter\def\csname GW230822_230337_MBTAMASSONE\endcsname{\reviewed{112.40}}
\expandafter\def\csname GW230823_142524_MBTAMASSONE\endcsname{\reviewed{61.52}}
\expandafter\def\csname GW230824_033047_MBTAMASSONE\endcsname{\reviewed{99.79}}
\expandafter\def\csname GW230824_135331_MBTAMASSONE\endcsname{\reviewed{\text{--}}}
\expandafter\def\csname GW230825_041334_MBTAMASSONE\endcsname{\reviewed{57.65}}
\expandafter\def\csname GW230830_064744_MBTAMASSONE\endcsname{\reviewed{\text{--}}}
\expandafter\def\csname GW230831_015414_MBTAMASSONE\endcsname{\reviewed{78.35}}
\expandafter\def\csname GW230831_134621_MBTAMASSONE\endcsname{\reviewed{18.97}}
\expandafter\def\csname GW230902_122814_MBTAMASSONE\endcsname{\reviewed{174.63}}
\expandafter\def\csname GW230902_150325_MBTAMASSONE\endcsname{\reviewed{\text{--}}}
\expandafter\def\csname GW230902_172430_MBTAMASSONE\endcsname{\reviewed{20.57}}
\expandafter\def\csname GW230902_224555_MBTAMASSONE\endcsname{\reviewed{\text{--}}}
\expandafter\def\csname GW230904_051013_MBTAMASSONE\endcsname{\reviewed{16.48}}
\expandafter\def\csname GW230904_152545_MBTAMASSONE\endcsname{\reviewed{13.34}}
\expandafter\def\csname GW230911_195324_MBTAMASSONE\endcsname{\reviewed{\text{--}}}
\expandafter\def\csname GW230914_111401_MBTAMASSONE\endcsname{\reviewed{93.81}}
\expandafter\def\csname GW230919_215712_MBTAMASSONE\endcsname{\reviewed{35.65}}
\expandafter\def\csname GW230920_064709_MBTAMASSONE\endcsname{\reviewed{29.04}}
\expandafter\def\csname GW230920_071124_MBTAMASSONE\endcsname{\reviewed{47.91}}
\expandafter\def\csname GW230922_020344_MBTAMASSONE\endcsname{\reviewed{47.53}}
\expandafter\def\csname GW230922_040658_MBTAMASSONE\endcsname{\reviewed{187.58}}
\expandafter\def\csname GW230924_124453_MBTAMASSONE\endcsname{\reviewed{44.92}}
\expandafter\def\csname GW230925_143957_MBTAMASSONE\endcsname{\reviewed{191.10}}
\expandafter\def\csname GW230927_043729_MBTAMASSONE\endcsname{\reviewed{47.76}}
\expandafter\def\csname GW230927_153832_MBTAMASSONE\endcsname{\reviewed{26.14}}
\expandafter\def\csname GW230928_215827_MBTAMASSONE\endcsname{\reviewed{100.45}}
\expandafter\def\csname GW230930_110730_MBTAMASSONE\endcsname{\reviewed{57.65}}
\expandafter\def\csname GW231001_140220_MBTAMASSONE\endcsname{\reviewed{149.12}}
\expandafter\def\csname GW231002_143916_MBTAMASSONE\endcsname{\reviewed{191.10}}
\expandafter\def\csname GW231004_232346_MBTAMASSONE\endcsname{\reviewed{\text{--}}}
\expandafter\def\csname GW231005_021030_MBTAMASSONE\endcsname{\reviewed{187.58}}
\expandafter\def\csname GW231005_091549_MBTAMASSONE\endcsname{\reviewed{38.17}}
\expandafter\def\csname GW231005_144455_MBTAMASSONE\endcsname{\reviewed{\text{--}}}
\expandafter\def\csname GW231007_134720_MBTAMASSONE\endcsname{\reviewed{\text{--}}}
\expandafter\def\csname GW231008_142521_MBTAMASSONE\endcsname{\reviewed{63.85}}
\expandafter\def\csname GW231013_135504_MBTAMASSONE\endcsname{\reviewed{\text{--}}}
\expandafter\def\csname GW231014_040532_MBTAMASSONE\endcsname{\reviewed{26.14}}
\expandafter\def\csname GW231018_233037_MBTAMASSONE\endcsname{\reviewed{18.66}}
\expandafter\def\csname GW231020_142947_MBTAMASSONE\endcsname{\reviewed{13.26}}
\expandafter\def\csname GW231024_023603_MBTAMASSONE\endcsname{\reviewed{\text{--}}}
\expandafter\def\csname GW231025_142306_MBTAMASSONE\endcsname{\reviewed{\text{--}}}
\expandafter\def\csname GW231026_130704_MBTAMASSONE\endcsname{\reviewed{30.46}}
\expandafter\def\csname GW231028_153006_MBTAMASSONE\endcsname{\reviewed{188.50}}
\expandafter\def\csname GW231029_111508_MBTAMASSONE\endcsname{\reviewed{\text{--}}}
\expandafter\def\csname GW231102_052214_MBTAMASSONE\endcsname{\reviewed{114.12}}
\expandafter\def\csname GW231102_071736_MBTAMASSONE\endcsname{\reviewed{109.72}}
\expandafter\def\csname GW231102_232433_MBTAMASSONE\endcsname{\reviewed{135.56}}
\expandafter\def\csname GW231104_133418_MBTAMASSONE\endcsname{\reviewed{18.67}}
\expandafter\def\csname GW231108_125142_MBTAMASSONE\endcsname{\reviewed{35.58}}
\expandafter\def\csname GW231110_040320_MBTAMASSONE\endcsname{\reviewed{33.67}}
\expandafter\def\csname GW231113_062050_MBTAMASSONE\endcsname{\reviewed{71.96}}
\expandafter\def\csname GW231113_112825_MBTAMASSONE\endcsname{\reviewed{\text{--}}}
\expandafter\def\csname GW231113_122623_MBTAMASSONE\endcsname{\reviewed{63.18}}
\expandafter\def\csname GW231113_150041_MBTAMASSONE\endcsname{\reviewed{43.92}}
\expandafter\def\csname GW231113_200417_MBTAMASSONE\endcsname{\reviewed{13.57}}
\expandafter\def\csname GW231114_043211_MBTAMASSONE\endcsname{\reviewed{29.66}}
\expandafter\def\csname GW231118_005626_MBTAMASSONE\endcsname{\reviewed{31.41}}
\expandafter\def\csname GW231118_071402_MBTAMASSONE\endcsname{\reviewed{78.35}}
\expandafter\def\csname GW231118_090602_MBTAMASSONE\endcsname{\reviewed{20.29}}
\expandafter\def\csname GW231119_075248_MBTAMASSONE\endcsname{\reviewed{99.79}}
\expandafter\def\csname GW231120_022103_MBTAMASSONE\endcsname{\reviewed{16.48}}
\expandafter\def\csname GW231123_135430_MBTAMASSONE\endcsname{\reviewed{282.65}}
\expandafter\def\csname GW231126_010928_MBTAMASSONE\endcsname{\reviewed{57.65}}
\expandafter\def\csname GW231127_061546_MBTAMASSONE\endcsname{\reviewed{78.85}}
\expandafter\def\csname GW231127_165300_MBTAMASSONE\endcsname{\reviewed{78.35}}
\expandafter\def\csname GW231129_081745_MBTAMASSONE\endcsname{\reviewed{57.65}}
\expandafter\def\csname GW231204_090648_MBTAMASSONE\endcsname{\reviewed{\text{--}}}
\expandafter\def\csname GW231206_010629_MBTAMASSONE\endcsname{\reviewed{95.99}}
\expandafter\def\csname GW231206_233134_MBTAMASSONE\endcsname{\reviewed{47.36}}
\expandafter\def\csname GW231206_233901_MBTAMASSONE\endcsname{\reviewed{47.53}}
\expandafter\def\csname GW231213_111417_MBTAMASSONE\endcsname{\reviewed{57.65}}
\expandafter\def\csname GW231220_173406_MBTAMASSONE\endcsname{\reviewed{\text{--}}}
\expandafter\def\csname GW231221_135041_MBTAMASSONE\endcsname{\reviewed{99.62}}
\expandafter\def\csname GW231223_032836_MBTAMASSONE\endcsname{\reviewed{73.30}}
\expandafter\def\csname GW231223_075055_MBTAMASSONE\endcsname{\reviewed{16.59}}
\expandafter\def\csname GW231223_202619_MBTAMASSONE\endcsname{\reviewed{\text{--}}}
\expandafter\def\csname GW231224_024321_MBTAMASSONE\endcsname{\reviewed{13.52}}
\expandafter\def\csname GW231226_101520_MBTAMASSONE\endcsname{\reviewed{47.76}}
\expandafter\def\csname GW231230_170116_MBTAMASSONE\endcsname{\reviewed{\text{--}}}
\expandafter\def\csname GW231231_120147_MBTAMASSONE\endcsname{\reviewed{48.18}}
\expandafter\def\csname GW231231_154016_MBTAMASSONE\endcsname{\reviewed{\text{--}}}
\expandafter\def\csname GW240104_164932_MBTAMASSONE\endcsname{\reviewed{\text{--}}}
\expandafter\def\csname GW240105_151143_MBTAMASSONE\endcsname{\reviewed{\text{--}}}
\expandafter\def\csname GW240107_013215_MBTAMASSONE\endcsname{\reviewed{109.41}}
\expandafter\def\csname GW240109_050431_MBTAMASSONE\endcsname{\reviewed{\text{--}}}

\expandafter\def\csname GW230517_044807_MBTAMASSTWO\endcsname{\reviewed{\text{--}}}
\expandafter\def\csname GW230518_125908_MBTAMASSTWO\endcsname{\reviewed{2.52}}
\expandafter\def\csname GW230528_145129_MBTAMASSTWO\endcsname{\reviewed{\text{--}}}
\expandafter\def\csname GW230529_181500_MBTAMASSTWO\endcsname{\reviewed{1.08}}
\expandafter\def\csname GW230531_141100_MBTAMASSTWO\endcsname{\reviewed{\text{--}}}
\expandafter\def\csname GW230601_224134_MBTAMASSTWO\endcsname{\reviewed{34.75}}
\expandafter\def\csname GW230603_174756_MBTAMASSTWO\endcsname{\reviewed{29.60}}
\expandafter\def\csname GW230605_065343_MBTAMASSTWO\endcsname{\reviewed{9.83}}
\expandafter\def\csname GW230606_004305_MBTAMASSTWO\endcsname{\reviewed{32.30}}
\expandafter\def\csname GW230606_024545_MBTAMASSTWO\endcsname{\reviewed{\text{--}}}
\expandafter\def\csname GW230606_065320_MBTAMASSTWO\endcsname{\reviewed{\text{--}}}
\expandafter\def\csname GW230608_205047_MBTAMASSTWO\endcsname{\reviewed{39.61}}
\expandafter\def\csname GW230609_010824_MBTAMASSTWO\endcsname{\reviewed{27.14}}
\expandafter\def\csname GW230609_064958_MBTAMASSTWO\endcsname{\reviewed{32.30}}
\expandafter\def\csname GW230610_061439_MBTAMASSTWO\endcsname{\reviewed{\text{--}}}
\expandafter\def\csname GW230615_160825_MBTAMASSTWO\endcsname{\reviewed{\text{--}}}
\expandafter\def\csname GW230618_102550_MBTAMASSTWO\endcsname{\reviewed{\text{--}}}
\expandafter\def\csname GW230624_113103_MBTAMASSTWO\endcsname{\reviewed{23.79}}
\expandafter\def\csname GW230624_214944_MBTAMASSTWO\endcsname{\reviewed{\text{--}}}
\expandafter\def\csname GW230625_211655_MBTAMASSTWO\endcsname{\reviewed{11.21}}
\expandafter\def\csname GW230627_015337_MBTAMASSTWO\endcsname{\reviewed{5.93}}
\expandafter\def\csname GW230628_231200_MBTAMASSTWO\endcsname{\reviewed{33.56}}
\expandafter\def\csname GW230630_070659_MBTAMASSTWO\endcsname{\reviewed{\text{--}}}
\expandafter\def\csname GW230630_125806_MBTAMASSTWO\endcsname{\reviewed{71.88}}
\expandafter\def\csname GW230630_234532_MBTAMASSTWO\endcsname{\reviewed{7.07}}
\expandafter\def\csname GW230702_162025_MBTAMASSTWO\endcsname{\reviewed{4.06}}
\expandafter\def\csname GW230702_185453_MBTAMASSTWO\endcsname{\reviewed{17.12}}
\expandafter\def\csname GW230704_021211_MBTAMASSTWO\endcsname{\reviewed{30.71}}
\expandafter\def\csname GW230704_212616_MBTAMASSTWO\endcsname{\reviewed{31.40}}
\expandafter\def\csname GW230706_104333_MBTAMASSTWO\endcsname{\reviewed{\text{--}}}
\expandafter\def\csname GW230707_124047_MBTAMASSTWO\endcsname{\reviewed{39.61}}
\expandafter\def\csname GW230708_053705_MBTAMASSTWO\endcsname{\reviewed{30.69}}
\expandafter\def\csname GW230708_071859_MBTAMASSTWO\endcsname{\reviewed{37.94}}
\expandafter\def\csname GW230708_230935_MBTAMASSTWO\endcsname{\reviewed{47.77}}
\expandafter\def\csname GW230709_063445_MBTAMASSTWO\endcsname{\reviewed{39.61}}
\expandafter\def\csname GW230709_122727_MBTAMASSTWO\endcsname{\reviewed{13.15}}
\expandafter\def\csname GW230712_090405_MBTAMASSTWO\endcsname{\reviewed{\text{--}}}
\expandafter\def\csname GW230717_102139_MBTAMASSTWO\endcsname{\reviewed{32.06}}
\expandafter\def\csname GW230721_222634_MBTAMASSTWO\endcsname{\reviewed{31.40}}
\expandafter\def\csname GW230723_084820_MBTAMASSTWO\endcsname{\reviewed{\text{--}}}
\expandafter\def\csname GW230723_101834_MBTAMASSTWO\endcsname{\reviewed{14.58}}
\expandafter\def\csname GW230726_002940_MBTAMASSTWO\endcsname{\reviewed{\text{--}}}
\expandafter\def\csname GW230728_083628_MBTAMASSTWO\endcsname{\reviewed{\text{--}}}
\expandafter\def\csname GW230729_082317_MBTAMASSTWO\endcsname{\reviewed{\text{--}}}
\expandafter\def\csname GW230731_215307_MBTAMASSTWO\endcsname{\reviewed{7.07}}
\expandafter\def\csname GW230803_033412_MBTAMASSTWO\endcsname{\reviewed{2.63}}
\expandafter\def\csname GW230805_034249_MBTAMASSTWO\endcsname{\reviewed{30.71}}
\expandafter\def\csname GW230806_204041_MBTAMASSTWO\endcsname{\reviewed{71.88}}
\expandafter\def\csname GW230807_205045_MBTAMASSTWO\endcsname{\reviewed{\text{--}}}
\expandafter\def\csname GW230811_032116_MBTAMASSTWO\endcsname{\reviewed{30.71}}
\expandafter\def\csname GW230814_061920_MBTAMASSTWO\endcsname{\reviewed{46.69}}
\expandafter\def\csname GW230814_230901_MBTAMASSTWO\endcsname{\reviewed{\text{--}}}
\expandafter\def\csname GW230817_212349_MBTAMASSTWO\endcsname{\reviewed{44.48}}
\expandafter\def\csname GW230819_171910_MBTAMASSTWO\endcsname{\reviewed{\text{--}}}
\expandafter\def\csname GW230820_212515_MBTAMASSTWO\endcsname{\reviewed{12.27}}
\expandafter\def\csname GW230822_230337_MBTAMASSTWO\endcsname{\reviewed{5.27}}
\expandafter\def\csname GW230823_142524_MBTAMASSTWO\endcsname{\reviewed{39.01}}
\expandafter\def\csname GW230824_033047_MBTAMASSTWO\endcsname{\reviewed{34.75}}
\expandafter\def\csname GW230824_135331_MBTAMASSTWO\endcsname{\reviewed{\text{--}}}
\expandafter\def\csname GW230825_041334_MBTAMASSTWO\endcsname{\reviewed{54.34}}
\expandafter\def\csname GW230830_064744_MBTAMASSTWO\endcsname{\reviewed{\text{--}}}
\expandafter\def\csname GW230831_015414_MBTAMASSTWO\endcsname{\reviewed{41.83}}
\expandafter\def\csname GW230831_134621_MBTAMASSTWO\endcsname{\reviewed{7.89}}
\expandafter\def\csname GW230902_122814_MBTAMASSTWO\endcsname{\reviewed{3.87}}
\expandafter\def\csname GW230902_150325_MBTAMASSTWO\endcsname{\reviewed{\text{--}}}
\expandafter\def\csname GW230902_172430_MBTAMASSTWO\endcsname{\reviewed{7.83}}
\expandafter\def\csname GW230902_224555_MBTAMASSTWO\endcsname{\reviewed{\text{--}}}
\expandafter\def\csname GW230904_051013_MBTAMASSTWO\endcsname{\reviewed{6.81}}
\expandafter\def\csname GW230904_152545_MBTAMASSTWO\endcsname{\reviewed{1.05}}
\expandafter\def\csname GW230911_195324_MBTAMASSTWO\endcsname{\reviewed{\text{--}}}
\expandafter\def\csname GW230914_111401_MBTAMASSTWO\endcsname{\reviewed{36.97}}
\expandafter\def\csname GW230919_215712_MBTAMASSTWO\endcsname{\reviewed{27.23}}
\expandafter\def\csname GW230920_064709_MBTAMASSTWO\endcsname{\reviewed{1.27}}
\expandafter\def\csname GW230920_071124_MBTAMASSTWO\endcsname{\reviewed{33.56}}
\expandafter\def\csname GW230922_020344_MBTAMASSTWO\endcsname{\reviewed{36.66}}
\expandafter\def\csname GW230922_040658_MBTAMASSTWO\endcsname{\reviewed{31.40}}
\expandafter\def\csname GW230924_124453_MBTAMASSTWO\endcsname{\reviewed{34.63}}
\expandafter\def\csname GW230925_143957_MBTAMASSTWO\endcsname{\reviewed{4.06}}
\expandafter\def\csname GW230927_043729_MBTAMASSTWO\endcsname{\reviewed{37.65}}
\expandafter\def\csname GW230927_153832_MBTAMASSTWO\endcsname{\reviewed{20.51}}
\expandafter\def\csname GW230928_215827_MBTAMASSTWO\endcsname{\reviewed{76.91}}
\expandafter\def\csname GW230930_110730_MBTAMASSTWO\endcsname{\reviewed{54.34}}
\expandafter\def\csname GW231001_140220_MBTAMASSTWO\endcsname{\reviewed{10.79}}
\expandafter\def\csname GW231002_143916_MBTAMASSTWO\endcsname{\reviewed{4.06}}
\expandafter\def\csname GW231004_232346_MBTAMASSTWO\endcsname{\reviewed{\text{--}}}
\expandafter\def\csname GW231005_021030_MBTAMASSTWO\endcsname{\reviewed{31.40}}
\expandafter\def\csname GW231005_091549_MBTAMASSTWO\endcsname{\reviewed{35.61}}
\expandafter\def\csname GW231005_144455_MBTAMASSTWO\endcsname{\reviewed{\text{--}}}
\expandafter\def\csname GW231007_134720_MBTAMASSTWO\endcsname{\reviewed{\text{--}}}
\expandafter\def\csname GW231008_142521_MBTAMASSTWO\endcsname{\reviewed{37.94}}
\expandafter\def\csname GW231013_135504_MBTAMASSTWO\endcsname{\reviewed{\text{--}}}
\expandafter\def\csname GW231014_040532_MBTAMASSTWO\endcsname{\reviewed{20.51}}
\expandafter\def\csname GW231018_233037_MBTAMASSTWO\endcsname{\reviewed{7.67}}
\expandafter\def\csname GW231020_142947_MBTAMASSTWO\endcsname{\reviewed{10.06}}
\expandafter\def\csname GW231024_023603_MBTAMASSTWO\endcsname{\reviewed{\text{--}}}
\expandafter\def\csname GW231025_142306_MBTAMASSTWO\endcsname{\reviewed{\text{--}}}
\expandafter\def\csname GW231026_130704_MBTAMASSTWO\endcsname{\reviewed{24.96}}
\expandafter\def\csname GW231028_153006_MBTAMASSTWO\endcsname{\reviewed{65.01}}
\expandafter\def\csname GW231029_111508_MBTAMASSTWO\endcsname{\reviewed{\text{--}}}
\expandafter\def\csname GW231102_052214_MBTAMASSTWO\endcsname{\reviewed{2.32}}
\expandafter\def\csname GW231102_071736_MBTAMASSTWO\endcsname{\reviewed{47.77}}
\expandafter\def\csname GW231102_232433_MBTAMASSTWO\endcsname{\reviewed{46.69}}
\expandafter\def\csname GW231104_133418_MBTAMASSTWO\endcsname{\reviewed{9.36}}
\expandafter\def\csname GW231108_125142_MBTAMASSTWO\endcsname{\reviewed{18.65}}
\expandafter\def\csname GW231110_040320_MBTAMASSTWO\endcsname{\reviewed{13.15}}
\expandafter\def\csname GW231113_062050_MBTAMASSTWO\endcsname{\reviewed{1.61}}
\expandafter\def\csname GW231113_112825_MBTAMASSTWO\endcsname{\reviewed{\text{--}}}
\expandafter\def\csname GW231113_122623_MBTAMASSTWO\endcsname{\reviewed{49.14}}
\expandafter\def\csname GW231113_150041_MBTAMASSTWO\endcsname{\reviewed{21.23}}
\expandafter\def\csname GW231113_200417_MBTAMASSTWO\endcsname{\reviewed{9.42}}
\expandafter\def\csname GW231114_043211_MBTAMASSTWO\endcsname{\reviewed{10.06}}
\expandafter\def\csname GW231118_005626_MBTAMASSTWO\endcsname{\reviewed{12.52}}
\expandafter\def\csname GW231118_071402_MBTAMASSTWO\endcsname{\reviewed{41.83}}
\expandafter\def\csname GW231118_090602_MBTAMASSTWO\endcsname{\reviewed{7.71}}
\expandafter\def\csname GW231119_075248_MBTAMASSTWO\endcsname{\reviewed{34.75}}
\expandafter\def\csname GW231120_022103_MBTAMASSTWO\endcsname{\reviewed{6.81}}
\expandafter\def\csname GW231123_135430_MBTAMASSTWO\endcsname{\reviewed{43.07}}
\expandafter\def\csname GW231126_010928_MBTAMASSTWO\endcsname{\reviewed{54.34}}
\expandafter\def\csname GW231127_061546_MBTAMASSTWO\endcsname{\reviewed{12.29}}
\expandafter\def\csname GW231127_165300_MBTAMASSTWO\endcsname{\reviewed{41.83}}
\expandafter\def\csname GW231129_081745_MBTAMASSTWO\endcsname{\reviewed{54.34}}
\expandafter\def\csname GW231204_090648_MBTAMASSTWO\endcsname{\reviewed{\text{--}}}
\expandafter\def\csname GW231206_010629_MBTAMASSTWO\endcsname{\reviewed{11.88}}
\expandafter\def\csname GW231206_233134_MBTAMASSTWO\endcsname{\reviewed{32.30}}
\expandafter\def\csname GW231206_233901_MBTAMASSTWO\endcsname{\reviewed{36.66}}
\expandafter\def\csname GW231213_111417_MBTAMASSTWO\endcsname{\reviewed{54.34}}
\expandafter\def\csname GW231220_173406_MBTAMASSTWO\endcsname{\reviewed{\text{--}}}
\expandafter\def\csname GW231221_135041_MBTAMASSTWO\endcsname{\reviewed{8.80}}
\expandafter\def\csname GW231223_032836_MBTAMASSTWO\endcsname{\reviewed{4.47}}
\expandafter\def\csname GW231223_075055_MBTAMASSTWO\endcsname{\reviewed{7.06}}
\expandafter\def\csname GW231223_202619_MBTAMASSTWO\endcsname{\reviewed{\text{--}}}
\expandafter\def\csname GW231224_024321_MBTAMASSTWO\endcsname{\reviewed{7.23}}
\expandafter\def\csname GW231226_101520_MBTAMASSTWO\endcsname{\reviewed{37.65}}
\expandafter\def\csname GW231230_170116_MBTAMASSTWO\endcsname{\reviewed{\text{--}}}
\expandafter\def\csname GW231231_120147_MBTAMASSTWO\endcsname{\reviewed{19.87}}
\expandafter\def\csname GW231231_154016_MBTAMASSTWO\endcsname{\reviewed{\text{--}}}
\expandafter\def\csname GW240104_164932_MBTAMASSTWO\endcsname{\reviewed{\text{--}}}
\expandafter\def\csname GW240105_151143_MBTAMASSTWO\endcsname{\reviewed{\text{--}}}
\expandafter\def\csname GW240107_013215_MBTAMASSTWO\endcsname{\reviewed{12.27}}
\expandafter\def\csname GW240109_050431_MBTAMASSTWO\endcsname{\reviewed{\text{--}}}

\expandafter\def\csname GW230517_044807_MBTAMASSRATIO\endcsname{\reviewed{\text{--}}}
\expandafter\def\csname GW230518_125908_MBTAMASSRATIO\endcsname{\reviewed{0.55}}
\expandafter\def\csname GW230528_145129_MBTAMASSRATIO\endcsname{\reviewed{\text{--}}}
\expandafter\def\csname GW230529_181500_MBTAMASSRATIO\endcsname{\reviewed{0.19}}
\expandafter\def\csname GW230531_141100_MBTAMASSRATIO\endcsname{\reviewed{\text{--}}}
\expandafter\def\csname GW230601_224134_MBTAMASSRATIO\endcsname{\reviewed{0.35}}
\expandafter\def\csname GW230603_174756_MBTAMASSRATIO\endcsname{\reviewed{0.76}}
\expandafter\def\csname GW230605_065343_MBTAMASSRATIO\endcsname{\reviewed{0.34}}
\expandafter\def\csname GW230606_004305_MBTAMASSRATIO\endcsname{\reviewed{0.68}}
\expandafter\def\csname GW230606_024545_MBTAMASSRATIO\endcsname{\reviewed{\text{--}}}
\expandafter\def\csname GW230606_065320_MBTAMASSRATIO\endcsname{\reviewed{\text{--}}}
\expandafter\def\csname GW230608_205047_MBTAMASSRATIO\endcsname{\reviewed{0.46}}
\expandafter\def\csname GW230609_010824_MBTAMASSRATIO\endcsname{\reviewed{0.33}}
\expandafter\def\csname GW230609_064958_MBTAMASSRATIO\endcsname{\reviewed{0.68}}
\expandafter\def\csname GW230610_061439_MBTAMASSRATIO\endcsname{\reviewed{\text{--}}}
\expandafter\def\csname GW230615_160825_MBTAMASSRATIO\endcsname{\reviewed{\text{--}}}
\expandafter\def\csname GW230618_102550_MBTAMASSRATIO\endcsname{\reviewed{\text{--}}}
\expandafter\def\csname GW230624_113103_MBTAMASSRATIO\endcsname{\reviewed{0.69}}
\expandafter\def\csname GW230624_214944_MBTAMASSRATIO\endcsname{\reviewed{\text{--}}}
\expandafter\def\csname GW230625_211655_MBTAMASSRATIO\endcsname{\reviewed{0.18}}
\expandafter\def\csname GW230627_015337_MBTAMASSRATIO\endcsname{\reviewed{0.64}}
\expandafter\def\csname GW230628_231200_MBTAMASSRATIO\endcsname{\reviewed{0.70}}
\expandafter\def\csname GW230630_070659_MBTAMASSRATIO\endcsname{\reviewed{\text{--}}}
\expandafter\def\csname GW230630_125806_MBTAMASSRATIO\endcsname{\reviewed{0.79}}
\expandafter\def\csname GW230630_234532_MBTAMASSRATIO\endcsname{\reviewed{0.50}}
\expandafter\def\csname GW230702_162025_MBTAMASSRATIO\endcsname{\reviewed{0.02}}
\expandafter\def\csname GW230702_185453_MBTAMASSRATIO\endcsname{\reviewed{0.19}}
\expandafter\def\csname GW230704_021211_MBTAMASSRATIO\endcsname{\reviewed{0.64}}
\expandafter\def\csname GW230704_212616_MBTAMASSRATIO\endcsname{\reviewed{0.17}}
\expandafter\def\csname GW230706_104333_MBTAMASSRATIO\endcsname{\reviewed{\text{--}}}
\expandafter\def\csname GW230707_124047_MBTAMASSRATIO\endcsname{\reviewed{0.46}}
\expandafter\def\csname GW230708_053705_MBTAMASSRATIO\endcsname{\reviewed{0.59}}
\expandafter\def\csname GW230708_071859_MBTAMASSRATIO\endcsname{\reviewed{0.59}}
\expandafter\def\csname GW230708_230935_MBTAMASSRATIO\endcsname{\reviewed{0.44}}
\expandafter\def\csname GW230709_063445_MBTAMASSRATIO\endcsname{\reviewed{0.46}}
\expandafter\def\csname GW230709_122727_MBTAMASSRATIO\endcsname{\reviewed{0.19}}
\expandafter\def\csname GW230712_090405_MBTAMASSRATIO\endcsname{\reviewed{\text{--}}}
\expandafter\def\csname GW230717_102139_MBTAMASSRATIO\endcsname{\reviewed{0.83}}
\expandafter\def\csname GW230721_222634_MBTAMASSRATIO\endcsname{\reviewed{0.17}}
\expandafter\def\csname GW230723_084820_MBTAMASSRATIO\endcsname{\reviewed{\text{--}}}
\expandafter\def\csname GW230723_101834_MBTAMASSRATIO\endcsname{\reviewed{0.71}}
\expandafter\def\csname GW230726_002940_MBTAMASSRATIO\endcsname{\reviewed{\text{--}}}
\expandafter\def\csname GW230728_083628_MBTAMASSRATIO\endcsname{\reviewed{\text{--}}}
\expandafter\def\csname GW230729_082317_MBTAMASSRATIO\endcsname{\reviewed{\text{--}}}
\expandafter\def\csname GW230731_215307_MBTAMASSRATIO\endcsname{\reviewed{0.40}}
\expandafter\def\csname GW230803_033412_MBTAMASSRATIO\endcsname{\reviewed{0.04}}
\expandafter\def\csname GW230805_034249_MBTAMASSRATIO\endcsname{\reviewed{0.64}}
\expandafter\def\csname GW230806_204041_MBTAMASSRATIO\endcsname{\reviewed{0.79}}
\expandafter\def\csname GW230807_205045_MBTAMASSRATIO\endcsname{\reviewed{\text{--}}}
\expandafter\def\csname GW230811_032116_MBTAMASSRATIO\endcsname{\reviewed{0.64}}
\expandafter\def\csname GW230814_061920_MBTAMASSRATIO\endcsname{\reviewed{0.34}}
\expandafter\def\csname GW230814_230901_MBTAMASSRATIO\endcsname{\reviewed{\text{--}}}
\expandafter\def\csname GW230817_212349_MBTAMASSRATIO\endcsname{\reviewed{0.86}}
\expandafter\def\csname GW230819_171910_MBTAMASSRATIO\endcsname{\reviewed{\text{--}}}
\expandafter\def\csname GW230820_212515_MBTAMASSRATIO\endcsname{\reviewed{0.11}}
\expandafter\def\csname GW230822_230337_MBTAMASSRATIO\endcsname{\reviewed{0.05}}
\expandafter\def\csname GW230823_142524_MBTAMASSRATIO\endcsname{\reviewed{0.63}}
\expandafter\def\csname GW230824_033047_MBTAMASSRATIO\endcsname{\reviewed{0.35}}
\expandafter\def\csname GW230824_135331_MBTAMASSRATIO\endcsname{\reviewed{\text{--}}}
\expandafter\def\csname GW230825_041334_MBTAMASSRATIO\endcsname{\reviewed{0.94}}
\expandafter\def\csname GW230830_064744_MBTAMASSRATIO\endcsname{\reviewed{\text{--}}}
\expandafter\def\csname GW230831_015414_MBTAMASSRATIO\endcsname{\reviewed{0.53}}
\expandafter\def\csname GW230831_134621_MBTAMASSRATIO\endcsname{\reviewed{0.42}}
\expandafter\def\csname GW230902_122814_MBTAMASSRATIO\endcsname{\reviewed{0.02}}
\expandafter\def\csname GW230902_150325_MBTAMASSRATIO\endcsname{\reviewed{\text{--}}}
\expandafter\def\csname GW230902_172430_MBTAMASSRATIO\endcsname{\reviewed{0.38}}
\expandafter\def\csname GW230902_224555_MBTAMASSRATIO\endcsname{\reviewed{\text{--}}}
\expandafter\def\csname GW230904_051013_MBTAMASSRATIO\endcsname{\reviewed{0.41}}
\expandafter\def\csname GW230904_152545_MBTAMASSRATIO\endcsname{\reviewed{0.08}}
\expandafter\def\csname GW230911_195324_MBTAMASSRATIO\endcsname{\reviewed{\text{--}}}
\expandafter\def\csname GW230914_111401_MBTAMASSRATIO\endcsname{\reviewed{0.39}}
\expandafter\def\csname GW230919_215712_MBTAMASSRATIO\endcsname{\reviewed{0.76}}
\expandafter\def\csname GW230920_064709_MBTAMASSRATIO\endcsname{\reviewed{0.04}}
\expandafter\def\csname GW230920_071124_MBTAMASSRATIO\endcsname{\reviewed{0.70}}
\expandafter\def\csname GW230922_020344_MBTAMASSRATIO\endcsname{\reviewed{0.77}}
\expandafter\def\csname GW230922_040658_MBTAMASSRATIO\endcsname{\reviewed{0.17}}
\expandafter\def\csname GW230924_124453_MBTAMASSRATIO\endcsname{\reviewed{0.77}}
\expandafter\def\csname GW230925_143957_MBTAMASSRATIO\endcsname{\reviewed{0.02}}
\expandafter\def\csname GW230927_043729_MBTAMASSRATIO\endcsname{\reviewed{0.79}}
\expandafter\def\csname GW230927_153832_MBTAMASSRATIO\endcsname{\reviewed{0.78}}
\expandafter\def\csname GW230928_215827_MBTAMASSRATIO\endcsname{\reviewed{0.77}}
\expandafter\def\csname GW230930_110730_MBTAMASSRATIO\endcsname{\reviewed{0.94}}
\expandafter\def\csname GW231001_140220_MBTAMASSRATIO\endcsname{\reviewed{0.07}}
\expandafter\def\csname GW231002_143916_MBTAMASSRATIO\endcsname{\reviewed{0.02}}
\expandafter\def\csname GW231004_232346_MBTAMASSRATIO\endcsname{\reviewed{\text{--}}}
\expandafter\def\csname GW231005_021030_MBTAMASSRATIO\endcsname{\reviewed{0.17}}
\expandafter\def\csname GW231005_091549_MBTAMASSRATIO\endcsname{\reviewed{0.93}}
\expandafter\def\csname GW231005_144455_MBTAMASSRATIO\endcsname{\reviewed{\text{--}}}
\expandafter\def\csname GW231007_134720_MBTAMASSRATIO\endcsname{\reviewed{\text{--}}}
\expandafter\def\csname GW231008_142521_MBTAMASSRATIO\endcsname{\reviewed{0.59}}
\expandafter\def\csname GW231013_135504_MBTAMASSRATIO\endcsname{\reviewed{\text{--}}}
\expandafter\def\csname GW231014_040532_MBTAMASSRATIO\endcsname{\reviewed{0.78}}
\expandafter\def\csname GW231018_233037_MBTAMASSRATIO\endcsname{\reviewed{0.41}}
\expandafter\def\csname GW231020_142947_MBTAMASSRATIO\endcsname{\reviewed{0.76}}
\expandafter\def\csname GW231024_023603_MBTAMASSRATIO\endcsname{\reviewed{\text{--}}}
\expandafter\def\csname GW231025_142306_MBTAMASSRATIO\endcsname{\reviewed{\text{--}}}
\expandafter\def\csname GW231026_130704_MBTAMASSRATIO\endcsname{\reviewed{0.82}}
\expandafter\def\csname GW231028_153006_MBTAMASSRATIO\endcsname{\reviewed{0.34}}
\expandafter\def\csname GW231029_111508_MBTAMASSRATIO\endcsname{\reviewed{\text{--}}}
\expandafter\def\csname GW231102_052214_MBTAMASSRATIO\endcsname{\reviewed{0.02}}
\expandafter\def\csname GW231102_071736_MBTAMASSRATIO\endcsname{\reviewed{0.44}}
\expandafter\def\csname GW231102_232433_MBTAMASSRATIO\endcsname{\reviewed{0.34}}
\expandafter\def\csname GW231104_133418_MBTAMASSRATIO\endcsname{\reviewed{0.50}}
\expandafter\def\csname GW231108_125142_MBTAMASSRATIO\endcsname{\reviewed{0.52}}
\expandafter\def\csname GW231110_040320_MBTAMASSRATIO\endcsname{\reviewed{0.39}}
\expandafter\def\csname GW231113_062050_MBTAMASSRATIO\endcsname{\reviewed{0.02}}
\expandafter\def\csname GW231113_112825_MBTAMASSRATIO\endcsname{\reviewed{\text{--}}}
\expandafter\def\csname GW231113_122623_MBTAMASSRATIO\endcsname{\reviewed{0.78}}
\expandafter\def\csname GW231113_150041_MBTAMASSRATIO\endcsname{\reviewed{0.48}}
\expandafter\def\csname GW231113_200417_MBTAMASSRATIO\endcsname{\reviewed{0.69}}
\expandafter\def\csname GW231114_043211_MBTAMASSRATIO\endcsname{\reviewed{0.34}}
\expandafter\def\csname GW231118_005626_MBTAMASSRATIO\endcsname{\reviewed{0.40}}
\expandafter\def\csname GW231118_071402_MBTAMASSRATIO\endcsname{\reviewed{0.53}}
\expandafter\def\csname GW231118_090602_MBTAMASSRATIO\endcsname{\reviewed{0.38}}
\expandafter\def\csname GW231119_075248_MBTAMASSRATIO\endcsname{\reviewed{0.35}}
\expandafter\def\csname GW231120_022103_MBTAMASSRATIO\endcsname{\reviewed{0.41}}
\expandafter\def\csname GW231123_135430_MBTAMASSRATIO\endcsname{\reviewed{0.15}}
\expandafter\def\csname GW231126_010928_MBTAMASSRATIO\endcsname{\reviewed{0.94}}
\expandafter\def\csname GW231127_061546_MBTAMASSRATIO\endcsname{\reviewed{0.16}}
\expandafter\def\csname GW231127_165300_MBTAMASSRATIO\endcsname{\reviewed{0.53}}
\expandafter\def\csname GW231129_081745_MBTAMASSRATIO\endcsname{\reviewed{0.94}}
\expandafter\def\csname GW231204_090648_MBTAMASSRATIO\endcsname{\reviewed{\text{--}}}
\expandafter\def\csname GW231206_010629_MBTAMASSRATIO\endcsname{\reviewed{0.12}}
\expandafter\def\csname GW231206_233134_MBTAMASSRATIO\endcsname{\reviewed{0.68}}
\expandafter\def\csname GW231206_233901_MBTAMASSRATIO\endcsname{\reviewed{0.77}}
\expandafter\def\csname GW231213_111417_MBTAMASSRATIO\endcsname{\reviewed{0.94}}
\expandafter\def\csname GW231220_173406_MBTAMASSRATIO\endcsname{\reviewed{\text{--}}}
\expandafter\def\csname GW231221_135041_MBTAMASSRATIO\endcsname{\reviewed{0.09}}
\expandafter\def\csname GW231223_032836_MBTAMASSRATIO\endcsname{\reviewed{0.06}}
\expandafter\def\csname GW231223_075055_MBTAMASSRATIO\endcsname{\reviewed{0.43}}
\expandafter\def\csname GW231223_202619_MBTAMASSRATIO\endcsname{\reviewed{\text{--}}}
\expandafter\def\csname GW231224_024321_MBTAMASSRATIO\endcsname{\reviewed{0.54}}
\expandafter\def\csname GW231226_101520_MBTAMASSRATIO\endcsname{\reviewed{0.79}}
\expandafter\def\csname GW231230_170116_MBTAMASSRATIO\endcsname{\reviewed{\text{--}}}
\expandafter\def\csname GW231231_120147_MBTAMASSRATIO\endcsname{\reviewed{0.41}}
\expandafter\def\csname GW231231_154016_MBTAMASSRATIO\endcsname{\reviewed{\text{--}}}
\expandafter\def\csname GW240104_164932_MBTAMASSRATIO\endcsname{\reviewed{\text{--}}}
\expandafter\def\csname GW240105_151143_MBTAMASSRATIO\endcsname{\reviewed{\text{--}}}
\expandafter\def\csname GW240107_013215_MBTAMASSRATIO\endcsname{\reviewed{0.11}}
\expandafter\def\csname GW240109_050431_MBTAMASSRATIO\endcsname{\reviewed{\text{--}}}

\expandafter\def\csname GW230517_044807_MBTACHIRPMASS\endcsname{\reviewed{\text{--}}}
\expandafter\def\csname GW230518_125908_MBTACHIRPMASS\endcsname{\reviewed{2.92}}
\expandafter\def\csname GW230528_145129_MBTACHIRPMASS\endcsname{\reviewed{\text{--}}}
\expandafter\def\csname GW230529_181500_MBTACHIRPMASS\endcsname{\reviewed{2.03}}
\expandafter\def\csname GW230531_141100_MBTACHIRPMASS\endcsname{\reviewed{\text{--}}}
\expandafter\def\csname GW230601_224134_MBTACHIRPMASS\endcsname{\reviewed{49.92}}
\expandafter\def\csname GW230603_174756_MBTACHIRPMASS\endcsname{\reviewed{29.48}}
\expandafter\def\csname GW230605_065343_MBTACHIRPMASS\endcsname{\reviewed{14.25}}
\expandafter\def\csname GW230606_004305_MBTACHIRPMASS\endcsname{\reviewed{33.93}}
\expandafter\def\csname GW230606_024545_MBTACHIRPMASS\endcsname{\reviewed{\text{--}}}
\expandafter\def\csname GW230606_065320_MBTACHIRPMASS\endcsname{\reviewed{\text{--}}}
\expandafter\def\csname GW230608_205047_MBTACHIRPMASS\endcsname{\reviewed{50.09}}
\expandafter\def\csname GW230609_010824_MBTACHIRPMASS\endcsname{\reviewed{39.69}}
\expandafter\def\csname GW230609_064958_MBTACHIRPMASS\endcsname{\reviewed{33.93}}
\expandafter\def\csname GW230610_061439_MBTACHIRPMASS\endcsname{\reviewed{\text{--}}}
\expandafter\def\csname GW230615_160825_MBTACHIRPMASS\endcsname{\reviewed{\text{--}}}
\expandafter\def\csname GW230618_102550_MBTACHIRPMASS\endcsname{\reviewed{\text{--}}}
\expandafter\def\csname GW230624_113103_MBTACHIRPMASS\endcsname{\reviewed{24.93}}
\expandafter\def\csname GW230624_214944_MBTACHIRPMASS\endcsname{\reviewed{\text{--}}}
\expandafter\def\csname GW230625_211655_MBTACHIRPMASS\endcsname{\reviewed{21.59}}
\expandafter\def\csname GW230627_015337_MBTACHIRPMASS\endcsname{\reviewed{6.42}}
\expandafter\def\csname GW230628_231200_MBTACHIRPMASS\endcsname{\reviewed{34.80}}
\expandafter\def\csname GW230630_070659_MBTACHIRPMASS\endcsname{\reviewed{\text{--}}}
\expandafter\def\csname GW230630_125806_MBTACHIRPMASS\endcsname{\reviewed{70.19}}
\expandafter\def\csname GW230630_234532_MBTACHIRPMASS\endcsname{\reviewed{8.59}}
\expandafter\def\csname GW230702_162025_MBTACHIRPMASS\endcsname{\reviewed{18.87}}
\expandafter\def\csname GW230702_185453_MBTACHIRPMASS\endcsname{\reviewed{31.89}}
\expandafter\def\csname GW230704_021211_MBTACHIRPMASS\endcsname{\reviewed{33.36}}
\expandafter\def\csname GW230704_212616_MBTACHIRPMASS\endcsname{\reviewed{62.23}}
\expandafter\def\csname GW230706_104333_MBTACHIRPMASS\endcsname{\reviewed{\text{--}}}
\expandafter\def\csname GW230707_124047_MBTACHIRPMASS\endcsname{\reviewed{50.09}}
\expandafter\def\csname GW230708_053705_MBTACHIRPMASS\endcsname{\reviewed{34.48}}
\expandafter\def\csname GW230708_071859_MBTACHIRPMASS\endcsname{\reviewed{42.56}}
\expandafter\def\csname GW230708_230935_MBTACHIRPMASS\endcsname{\reviewed{61.98}}
\expandafter\def\csname GW230709_063445_MBTACHIRPMASS\endcsname{\reviewed{50.09}}
\expandafter\def\csname GW230709_122727_MBTACHIRPMASS\endcsname{\reviewed{24.66}}
\expandafter\def\csname GW230712_090405_MBTACHIRPMASS\endcsname{\reviewed{\text{--}}}
\expandafter\def\csname GW230717_102139_MBTACHIRPMASS\endcsname{\reviewed{30.57}}
\expandafter\def\csname GW230721_222634_MBTACHIRPMASS\endcsname{\reviewed{62.23}}
\expandafter\def\csname GW230723_084820_MBTACHIRPMASS\endcsname{\reviewed{\text{--}}}
\expandafter\def\csname GW230723_101834_MBTACHIRPMASS\endcsname{\reviewed{15.00}}
\expandafter\def\csname GW230726_002940_MBTACHIRPMASS\endcsname{\reviewed{\text{--}}}
\expandafter\def\csname GW230728_083628_MBTACHIRPMASS\endcsname{\reviewed{\text{--}}}
\expandafter\def\csname GW230729_082317_MBTACHIRPMASS\endcsname{\reviewed{\text{--}}}
\expandafter\def\csname GW230731_215307_MBTACHIRPMASS\endcsname{\reviewed{9.49}}
\expandafter\def\csname GW230803_033412_MBTACHIRPMASS\endcsname{\reviewed{9.89}}
\expandafter\def\csname GW230805_034249_MBTACHIRPMASS\endcsname{\reviewed{33.36}}
\expandafter\def\csname GW230806_204041_MBTACHIRPMASS\endcsname{\reviewed{70.19}}
\expandafter\def\csname GW230807_205045_MBTACHIRPMASS\endcsname{\reviewed{\text{--}}}
\expandafter\def\csname GW230811_032116_MBTACHIRPMASS\endcsname{\reviewed{33.36}}
\expandafter\def\csname GW230814_061920_MBTACHIRPMASS\endcsname{\reviewed{67.41}}
\expandafter\def\csname GW230814_230901_MBTACHIRPMASS\endcsname{\reviewed{\text{--}}}
\expandafter\def\csname GW230817_212349_MBTACHIRPMASS\endcsname{\reviewed{41.77}}
\expandafter\def\csname GW230819_171910_MBTACHIRPMASS\endcsname{\reviewed{\text{--}}}
\expandafter\def\csname GW230820_212515_MBTACHIRPMASS\endcsname{\reviewed{28.82}}
\expandafter\def\csname GW230822_230337_MBTACHIRPMASS\endcsname{\reviewed{17.76}}
\expandafter\def\csname GW230823_142524_MBTACHIRPMASS\endcsname{\reviewed{42.43}}
\expandafter\def\csname GW230824_033047_MBTACHIRPMASS\endcsname{\reviewed{49.92}}
\expandafter\def\csname GW230824_135331_MBTACHIRPMASS\endcsname{\reviewed{\text{--}}}
\expandafter\def\csname GW230825_041334_MBTACHIRPMASS\endcsname{\reviewed{48.72}}
\expandafter\def\csname GW230830_064744_MBTACHIRPMASS\endcsname{\reviewed{\text{--}}}
\expandafter\def\csname GW230831_015414_MBTACHIRPMASS\endcsname{\reviewed{49.35}}
\expandafter\def\csname GW230831_134621_MBTACHIRPMASS\endcsname{\reviewed{10.45}}
\expandafter\def\csname GW230902_122814_MBTACHIRPMASS\endcsname{\reviewed{17.68}}
\expandafter\def\csname GW230902_150325_MBTACHIRPMASS\endcsname{\reviewed{\text{--}}}
\expandafter\def\csname GW230902_172430_MBTACHIRPMASS\endcsname{\reviewed{10.80}}
\expandafter\def\csname GW230902_224555_MBTACHIRPMASS\endcsname{\reviewed{\text{--}}}
\expandafter\def\csname GW230904_051013_MBTACHIRPMASS\endcsname{\reviewed{9.05}}
\expandafter\def\csname GW230904_152545_MBTACHIRPMASS\endcsname{\reviewed{2.85}}
\expandafter\def\csname GW230911_195324_MBTACHIRPMASS\endcsname{\reviewed{\text{--}}}
\expandafter\def\csname GW230914_111401_MBTACHIRPMASS\endcsname{\reviewed{50.21}}
\expandafter\def\csname GW230919_215712_MBTACHIRPMASS\endcsname{\reviewed{27.08}}
\expandafter\def\csname GW230920_064709_MBTACHIRPMASS\endcsname{\reviewed{4.40}}
\expandafter\def\csname GW230920_071124_MBTACHIRPMASS\endcsname{\reviewed{34.80}}
\expandafter\def\csname GW230922_020344_MBTACHIRPMASS\endcsname{\reviewed{36.28}}
\expandafter\def\csname GW230922_040658_MBTACHIRPMASS\endcsname{\reviewed{62.23}}
\expandafter\def\csname GW230924_124453_MBTACHIRPMASS\endcsname{\reviewed{34.28}}
\expandafter\def\csname GW230925_143957_MBTACHIRPMASS\endcsname{\reviewed{18.87}}
\expandafter\def\csname GW230927_043729_MBTACHIRPMASS\endcsname{\reviewed{36.87}}
\expandafter\def\csname GW230927_153832_MBTACHIRPMASS\endcsname{\reviewed{20.13}}
\expandafter\def\csname GW230928_215827_MBTACHIRPMASS\endcsname{\reviewed{76.38}}
\expandafter\def\csname GW230930_110730_MBTACHIRPMASS\endcsname{\reviewed{48.72}}
\expandafter\def\csname GW231001_140220_MBTACHIRPMASS\endcsname{\reviewed{30.42}}
\expandafter\def\csname GW231002_143916_MBTACHIRPMASS\endcsname{\reviewed{18.87}}
\expandafter\def\csname GW231004_232346_MBTACHIRPMASS\endcsname{\reviewed{\text{--}}}
\expandafter\def\csname GW231005_021030_MBTACHIRPMASS\endcsname{\reviewed{62.23}}
\expandafter\def\csname GW231005_091549_MBTACHIRPMASS\endcsname{\reviewed{32.09}}
\expandafter\def\csname GW231005_144455_MBTACHIRPMASS\endcsname{\reviewed{\text{--}}}
\expandafter\def\csname GW231007_134720_MBTACHIRPMASS\endcsname{\reviewed{\text{--}}}
\expandafter\def\csname GW231008_142521_MBTACHIRPMASS\endcsname{\reviewed{42.56}}
\expandafter\def\csname GW231013_135504_MBTACHIRPMASS\endcsname{\reviewed{\text{--}}}
\expandafter\def\csname GW231014_040532_MBTACHIRPMASS\endcsname{\reviewed{20.13}}
\expandafter\def\csname GW231018_233037_MBTACHIRPMASS\endcsname{\reviewed{10.22}}
\expandafter\def\csname GW231020_142947_MBTACHIRPMASS\endcsname{\reviewed{10.04}}
\expandafter\def\csname GW231024_023603_MBTACHIRPMASS\endcsname{\reviewed{\text{--}}}
\expandafter\def\csname GW231025_142306_MBTACHIRPMASS\endcsname{\reviewed{\text{--}}}
\expandafter\def\csname GW231026_130704_MBTACHIRPMASS\endcsname{\reviewed{23.98}}
\expandafter\def\csname GW231028_153006_MBTACHIRPMASS\endcsname{\reviewed{93.80}}
\expandafter\def\csname GW231029_111508_MBTACHIRPMASS\endcsname{\reviewed{\text{--}}}
\expandafter\def\csname GW231102_052214_MBTACHIRPMASS\endcsname{\reviewed{10.98}}
\expandafter\def\csname GW231102_071736_MBTACHIRPMASS\endcsname{\reviewed{61.98}}
\expandafter\def\csname GW231102_232433_MBTACHIRPMASS\endcsname{\reviewed{67.41}}
\expandafter\def\csname GW231104_133418_MBTACHIRPMASS\endcsname{\reviewed{11.38}}
\expandafter\def\csname GW231108_125142_MBTACHIRPMASS\endcsname{\reviewed{22.20}}
\expandafter\def\csname GW231110_040320_MBTACHIRPMASS\endcsname{\reviewed{17.93}}
\expandafter\def\csname GW231113_062050_MBTACHIRPMASS\endcsname{\reviewed{7.32}}
\expandafter\def\csname GW231113_112825_MBTACHIRPMASS\endcsname{\reviewed{\text{--}}}
\expandafter\def\csname GW231113_122623_MBTACHIRPMASS\endcsname{\reviewed{48.43}}
\expandafter\def\csname GW231113_150041_MBTACHIRPMASS\endcsname{\reviewed{26.24}}
\expandafter\def\csname GW231113_200417_MBTACHIRPMASS\endcsname{\reviewed{9.81}}
\expandafter\def\csname GW231114_043211_MBTACHIRPMASS\endcsname{\reviewed{14.62}}
\expandafter\def\csname GW231118_005626_MBTACHIRPMASS\endcsname{\reviewed{16.91}}
\expandafter\def\csname GW231118_071402_MBTACHIRPMASS\endcsname{\reviewed{49.35}}
\expandafter\def\csname GW231118_090602_MBTACHIRPMASS\endcsname{\reviewed{10.64}}
\expandafter\def\csname GW231119_075248_MBTACHIRPMASS\endcsname{\reviewed{49.92}}
\expandafter\def\csname GW231120_022103_MBTACHIRPMASS\endcsname{\reviewed{9.05}}
\expandafter\def\csname GW231123_135430_MBTACHIRPMASS\endcsname{\reviewed{88.85}}
\expandafter\def\csname GW231126_010928_MBTACHIRPMASS\endcsname{\reviewed{48.72}}
\expandafter\def\csname GW231127_061546_MBTACHIRPMASS\endcsname{\reviewed{25.11}}
\expandafter\def\csname GW231127_165300_MBTACHIRPMASS\endcsname{\reviewed{49.35}}
\expandafter\def\csname GW231129_081745_MBTACHIRPMASS\endcsname{\reviewed{48.72}}
\expandafter\def\csname GW231204_090648_MBTACHIRPMASS\endcsname{\reviewed{\text{--}}}
\expandafter\def\csname GW231206_010629_MBTACHIRPMASS\endcsname{\reviewed{26.77}}
\expandafter\def\csname GW231206_233134_MBTACHIRPMASS\endcsname{\reviewed{33.93}}
\expandafter\def\csname GW231206_233901_MBTACHIRPMASS\endcsname{\reviewed{36.28}}
\expandafter\def\csname GW231213_111417_MBTACHIRPMASS\endcsname{\reviewed{48.72}}
\expandafter\def\csname GW231220_173406_MBTACHIRPMASS\endcsname{\reviewed{\text{--}}}
\expandafter\def\csname GW231221_135041_MBTACHIRPMASS\endcsname{\reviewed{22.83}}
\expandafter\def\csname GW231223_032836_MBTACHIRPMASS\endcsname{\reviewed{13.52}}
\expandafter\def\csname GW231223_075055_MBTACHIRPMASS\endcsname{\reviewed{9.26}}
\expandafter\def\csname GW231223_202619_MBTACHIRPMASS\endcsname{\reviewed{\text{--}}}
\expandafter\def\csname GW231224_024321_MBTACHIRPMASS\endcsname{\reviewed{8.52}}
\expandafter\def\csname GW231226_101520_MBTACHIRPMASS\endcsname{\reviewed{36.87}}
\expandafter\def\csname GW231230_170116_MBTACHIRPMASS\endcsname{\reviewed{\text{--}}}
\expandafter\def\csname GW231231_120147_MBTACHIRPMASS\endcsname{\reviewed{26.43}}
\expandafter\def\csname GW231231_154016_MBTACHIRPMASS\endcsname{\reviewed{\text{--}}}
\expandafter\def\csname GW240104_164932_MBTACHIRPMASS\endcsname{\reviewed{\text{--}}}
\expandafter\def\csname GW240105_151143_MBTACHIRPMASS\endcsname{\reviewed{\text{--}}}
\expandafter\def\csname GW240107_013215_MBTACHIRPMASS\endcsname{\reviewed{28.82}}
\expandafter\def\csname GW240109_050431_MBTACHIRPMASS\endcsname{\reviewed{\text{--}}}

\expandafter\def\csname GW230517_044807_PYCBCMASSONE\endcsname{\reviewed{\text{--}}}
\expandafter\def\csname GW230518_125908_PYCBCMASSONE\endcsname{\reviewed{8.60}}
\expandafter\def\csname GW230528_145129_PYCBCMASSONE\endcsname{\reviewed{\text{--}}}
\expandafter\def\csname GW230529_181500_PYCBCMASSONE\endcsname{\reviewed{3.07}}
\expandafter\def\csname GW230531_141100_PYCBCMASSONE\endcsname{\reviewed{63.18}}
\expandafter\def\csname GW230601_224134_PYCBCMASSONE\endcsname{\reviewed{94.92}}
\expandafter\def\csname GW230603_174756_PYCBCMASSONE\endcsname{\reviewed{34.96}}
\expandafter\def\csname GW230605_065343_PYCBCMASSONE\endcsname{\reviewed{17.78}}
\expandafter\def\csname GW230606_004305_PYCBCMASSONE\endcsname{\reviewed{62.60}}
\expandafter\def\csname GW230606_024545_PYCBCMASSONE\endcsname{\reviewed{50.03}}
\expandafter\def\csname GW230606_065320_PYCBCMASSONE\endcsname{\reviewed{\text{--}}}
\expandafter\def\csname GW230608_205047_PYCBCMASSONE\endcsname{\reviewed{\text{--}}}
\expandafter\def\csname GW230609_010824_PYCBCMASSONE\endcsname{\reviewed{63.18}}
\expandafter\def\csname GW230609_064958_PYCBCMASSONE\endcsname{\reviewed{50.03}}
\expandafter\def\csname GW230610_061439_PYCBCMASSONE\endcsname{\reviewed{\text{--}}}
\expandafter\def\csname GW230615_160825_PYCBCMASSONE\endcsname{\reviewed{\text{--}}}
\expandafter\def\csname GW230618_102550_PYCBCMASSONE\endcsname{\reviewed{94.92}}
\expandafter\def\csname GW230624_113103_PYCBCMASSONE\endcsname{\reviewed{37.39}}
\expandafter\def\csname GW230624_214944_PYCBCMASSONE\endcsname{\reviewed{31.60}}
\expandafter\def\csname GW230625_211655_PYCBCMASSONE\endcsname{\reviewed{70.67}}
\expandafter\def\csname GW230627_015337_PYCBCMASSONE\endcsname{\reviewed{17.08}}
\expandafter\def\csname GW230628_231200_PYCBCMASSONE\endcsname{\reviewed{46.85}}
\expandafter\def\csname GW230630_070659_PYCBCMASSONE\endcsname{\reviewed{\text{--}}}
\expandafter\def\csname GW230630_125806_PYCBCMASSONE\endcsname{\reviewed{74.30}}
\expandafter\def\csname GW230630_234532_PYCBCMASSONE\endcsname{\reviewed{17.88}}
\expandafter\def\csname GW230702_162025_PYCBCMASSONE\endcsname{\reviewed{\text{--}}}
\expandafter\def\csname GW230702_185453_PYCBCMASSONE\endcsname{\reviewed{55.91}}
\expandafter\def\csname GW230704_021211_PYCBCMASSONE\endcsname{\reviewed{43.75}}
\expandafter\def\csname GW230704_212616_PYCBCMASSONE\endcsname{\reviewed{\text{--}}}
\expandafter\def\csname GW230706_104333_PYCBCMASSONE\endcsname{\reviewed{18.64}}
\expandafter\def\csname GW230707_124047_PYCBCMASSONE\endcsname{\reviewed{74.30}}
\expandafter\def\csname GW230708_053705_PYCBCMASSONE\endcsname{\reviewed{43.75}}
\expandafter\def\csname GW230708_071859_PYCBCMASSONE\endcsname{\reviewed{62.39}}
\expandafter\def\csname GW230708_230935_PYCBCMASSONE\endcsname{\reviewed{74.30}}
\expandafter\def\csname GW230709_063445_PYCBCMASSONE\endcsname{\reviewed{74.30}}
\expandafter\def\csname GW230709_122727_PYCBCMASSONE\endcsname{\reviewed{74.30}}
\expandafter\def\csname GW230712_090405_PYCBCMASSONE\endcsname{\reviewed{50.03}}
\expandafter\def\csname GW230717_102139_PYCBCMASSONE\endcsname{\reviewed{43.64}}
\expandafter\def\csname GW230721_222634_PYCBCMASSONE\endcsname{\reviewed{\text{--}}}
\expandafter\def\csname GW230723_084820_PYCBCMASSONE\endcsname{\reviewed{\text{--}}}
\expandafter\def\csname GW230723_101834_PYCBCMASSONE\endcsname{\reviewed{26.73}}
\expandafter\def\csname GW230726_002940_PYCBCMASSONE\endcsname{\reviewed{39.48}}
\expandafter\def\csname GW230728_083628_PYCBCMASSONE\endcsname{\reviewed{\text{--}}}
\expandafter\def\csname GW230729_082317_PYCBCMASSONE\endcsname{\reviewed{17.77}}
\expandafter\def\csname GW230731_215307_PYCBCMASSONE\endcsname{\reviewed{14.31}}
\expandafter\def\csname GW230803_033412_PYCBCMASSONE\endcsname{\reviewed{63.18}}
\expandafter\def\csname GW230805_034249_PYCBCMASSONE\endcsname{\reviewed{46.49}}
\expandafter\def\csname GW230806_204041_PYCBCMASSONE\endcsname{\reviewed{74.30}}
\expandafter\def\csname GW230807_205045_PYCBCMASSONE\endcsname{\reviewed{\text{--}}}
\expandafter\def\csname GW230811_032116_PYCBCMASSONE\endcsname{\reviewed{46.49}}
\expandafter\def\csname GW230814_061920_PYCBCMASSONE\endcsname{\reviewed{74.30}}
\expandafter\def\csname GW230814_230901_PYCBCMASSONE\endcsname{\reviewed{42.20}}
\expandafter\def\csname GW230817_212349_PYCBCMASSONE\endcsname{\reviewed{50.03}}
\expandafter\def\csname GW230819_171910_PYCBCMASSONE\endcsname{\reviewed{120.90}}
\expandafter\def\csname GW230820_212515_PYCBCMASSONE\endcsname{\reviewed{94.92}}
\expandafter\def\csname GW230822_230337_PYCBCMASSONE\endcsname{\reviewed{74.30}}
\expandafter\def\csname GW230823_142524_PYCBCMASSONE\endcsname{\reviewed{62.39}}
\expandafter\def\csname GW230824_033047_PYCBCMASSONE\endcsname{\reviewed{74.30}}
\expandafter\def\csname GW230824_135331_PYCBCMASSONE\endcsname{\reviewed{\text{--}}}
\expandafter\def\csname GW230825_041334_PYCBCMASSONE\endcsname{\reviewed{70.67}}
\expandafter\def\csname GW230830_064744_PYCBCMASSONE\endcsname{\reviewed{\text{--}}}
\expandafter\def\csname GW230831_015414_PYCBCMASSONE\endcsname{\reviewed{63.18}}
\expandafter\def\csname GW230831_134621_PYCBCMASSONE\endcsname{\reviewed{14.42}}
\expandafter\def\csname GW230902_122814_PYCBCMASSONE\endcsname{\reviewed{\text{--}}}
\expandafter\def\csname GW230902_150325_PYCBCMASSONE\endcsname{\reviewed{\text{--}}}
\expandafter\def\csname GW230902_172430_PYCBCMASSONE\endcsname{\reviewed{15.75}}
\expandafter\def\csname GW230902_224555_PYCBCMASSONE\endcsname{\reviewed{74.30}}
\expandafter\def\csname GW230904_051013_PYCBCMASSONE\endcsname{\reviewed{13.90}}
\expandafter\def\csname GW230904_152545_PYCBCMASSONE\endcsname{\reviewed{4.53}}
\expandafter\def\csname GW230911_195324_PYCBCMASSONE\endcsname{\reviewed{37.74}}
\expandafter\def\csname GW230914_111401_PYCBCMASSONE\endcsname{\reviewed{74.30}}
\expandafter\def\csname GW230919_215712_PYCBCMASSONE\endcsname{\reviewed{34.42}}
\expandafter\def\csname GW230920_064709_PYCBCMASSONE\endcsname{\reviewed{5.50}}
\expandafter\def\csname GW230920_071124_PYCBCMASSONE\endcsname{\reviewed{50.03}}
\expandafter\def\csname GW230922_020344_PYCBCMASSONE\endcsname{\reviewed{50.03}}
\expandafter\def\csname GW230922_040658_PYCBCMASSONE\endcsname{\reviewed{146.52}}
\expandafter\def\csname GW230924_124453_PYCBCMASSONE\endcsname{\reviewed{39.48}}
\expandafter\def\csname GW230925_143957_PYCBCMASSONE\endcsname{\reviewed{\text{--}}}
\expandafter\def\csname GW230927_043729_PYCBCMASSONE\endcsname{\reviewed{62.39}}
\expandafter\def\csname GW230927_153832_PYCBCMASSONE\endcsname{\reviewed{27.47}}
\expandafter\def\csname GW230928_215827_PYCBCMASSONE\endcsname{\reviewed{88.93}}
\expandafter\def\csname GW230930_110730_PYCBCMASSONE\endcsname{\reviewed{62.39}}
\expandafter\def\csname GW231001_140220_PYCBCMASSONE\endcsname{\reviewed{74.30}}
\expandafter\def\csname GW231002_143916_PYCBCMASSONE\endcsname{\reviewed{157.69}}
\expandafter\def\csname GW231004_232346_PYCBCMASSONE\endcsname{\reviewed{\text{--}}}
\expandafter\def\csname GW231005_021030_PYCBCMASSONE\endcsname{\reviewed{157.69}}
\expandafter\def\csname GW231005_091549_PYCBCMASSONE\endcsname{\reviewed{46.49}}
\expandafter\def\csname GW231005_144455_PYCBCMASSONE\endcsname{\reviewed{63.18}}
\expandafter\def\csname GW231007_134720_PYCBCMASSONE\endcsname{\reviewed{\text{--}}}
\expandafter\def\csname GW231008_142521_PYCBCMASSONE\endcsname{\reviewed{63.18}}
\expandafter\def\csname GW231013_135504_PYCBCMASSONE\endcsname{\reviewed{5.24}}
\expandafter\def\csname GW231014_040532_PYCBCMASSONE\endcsname{\reviewed{27.42}}
\expandafter\def\csname GW231018_233037_PYCBCMASSONE\endcsname{\reviewed{16.39}}
\expandafter\def\csname GW231020_142947_PYCBCMASSONE\endcsname{\reviewed{13.03}}
\expandafter\def\csname GW231024_023603_PYCBCMASSONE\endcsname{\reviewed{\text{--}}}
\expandafter\def\csname GW231025_142306_PYCBCMASSONE\endcsname{\reviewed{\text{--}}}
\expandafter\def\csname GW231026_130704_PYCBCMASSONE\endcsname{\reviewed{62.39}}
\expandafter\def\csname GW231028_153006_PYCBCMASSONE\endcsname{\reviewed{169.26}}
\expandafter\def\csname GW231029_111508_PYCBCMASSONE\endcsname{\reviewed{\text{--}}}
\expandafter\def\csname GW231102_052214_PYCBCMASSONE\endcsname{\reviewed{\text{--}}}
\expandafter\def\csname GW231102_071736_PYCBCMASSONE\endcsname{\reviewed{109.91}}
\expandafter\def\csname GW231102_232433_PYCBCMASSONE\endcsname{\reviewed{\text{--}}}
\expandafter\def\csname GW231104_133418_PYCBCMASSONE\endcsname{\reviewed{14.98}}
\expandafter\def\csname GW231108_125142_PYCBCMASSONE\endcsname{\reviewed{43.04}}
\expandafter\def\csname GW231110_040320_PYCBCMASSONE\endcsname{\reviewed{26.10}}
\expandafter\def\csname GW231113_062050_PYCBCMASSONE\endcsname{\reviewed{74.30}}
\expandafter\def\csname GW231113_112825_PYCBCMASSONE\endcsname{\reviewed{\text{--}}}
\expandafter\def\csname GW231113_122623_PYCBCMASSONE\endcsname{\reviewed{54.89}}
\expandafter\def\csname GW231113_150041_PYCBCMASSONE\endcsname{\reviewed{74.30}}
\expandafter\def\csname GW231113_200417_PYCBCMASSONE\endcsname{\reviewed{14.09}}
\expandafter\def\csname GW231114_043211_PYCBCMASSONE\endcsname{\reviewed{18.96}}
\expandafter\def\csname GW231118_005626_PYCBCMASSONE\endcsname{\reviewed{28.27}}
\expandafter\def\csname GW231118_071402_PYCBCMASSONE\endcsname{\reviewed{63.18}}
\expandafter\def\csname GW231118_090602_PYCBCMASSONE\endcsname{\reviewed{23.64}}
\expandafter\def\csname GW231119_075248_PYCBCMASSONE\endcsname{\reviewed{74.30}}
\expandafter\def\csname GW231120_022103_PYCBCMASSONE\endcsname{\reviewed{13.25}}
\expandafter\def\csname GW231123_135430_PYCBCMASSONE\endcsname{\reviewed{222.21}}
\expandafter\def\csname GW231126_010928_PYCBCMASSONE\endcsname{\reviewed{62.60}}
\expandafter\def\csname GW231127_061546_PYCBCMASSONE\endcsname{\reviewed{62.39}}
\expandafter\def\csname GW231127_165300_PYCBCMASSONE\endcsname{\reviewed{63.18}}
\expandafter\def\csname GW231129_081745_PYCBCMASSONE\endcsname{\reviewed{63.18}}
\expandafter\def\csname GW231204_090648_PYCBCMASSONE\endcsname{\reviewed{\text{--}}}
\expandafter\def\csname GW231206_010629_PYCBCMASSONE\endcsname{\reviewed{70.67}}
\expandafter\def\csname GW231206_233134_PYCBCMASSONE\endcsname{\reviewed{50.03}}
\expandafter\def\csname GW231206_233901_PYCBCMASSONE\endcsname{\reviewed{50.03}}
\expandafter\def\csname GW231213_111417_PYCBCMASSONE\endcsname{\reviewed{62.39}}
\expandafter\def\csname GW231220_173406_PYCBCMASSONE\endcsname{\reviewed{74.30}}
\expandafter\def\csname GW231221_135041_PYCBCMASSONE\endcsname{\reviewed{88.93}}
\expandafter\def\csname GW231223_032836_PYCBCMASSONE\endcsname{\reviewed{74.30}}
\expandafter\def\csname GW231223_075055_PYCBCMASSONE\endcsname{\reviewed{18.41}}
\expandafter\def\csname GW231223_202619_PYCBCMASSONE\endcsname{\reviewed{12.80}}
\expandafter\def\csname GW231224_024321_PYCBCMASSONE\endcsname{\reviewed{11.24}}
\expandafter\def\csname GW231226_101520_PYCBCMASSONE\endcsname{\reviewed{46.19}}
\expandafter\def\csname GW231230_170116_PYCBCMASSONE\endcsname{\reviewed{\text{--}}}
\expandafter\def\csname GW231231_120147_PYCBCMASSONE\endcsname{\reviewed{63.18}}
\expandafter\def\csname GW231231_154016_PYCBCMASSONE\endcsname{\reviewed{29.43}}
\expandafter\def\csname GW240104_164932_PYCBCMASSONE\endcsname{\reviewed{42.39}}
\expandafter\def\csname GW240105_151143_PYCBCMASSONE\endcsname{\reviewed{84.69}}
\expandafter\def\csname GW240107_013215_PYCBCMASSONE\endcsname{\reviewed{63.18}}
\expandafter\def\csname GW240109_050431_PYCBCMASSONE\endcsname{\reviewed{35.56}}

\expandafter\def\csname GW230517_044807_PYCBCMASSTWO\endcsname{\reviewed{\text{--}}}
\expandafter\def\csname GW230518_125908_PYCBCMASSTWO\endcsname{\reviewed{1.52}}
\expandafter\def\csname GW230528_145129_PYCBCMASSTWO\endcsname{\reviewed{\text{--}}}
\expandafter\def\csname GW230529_181500_PYCBCMASSTWO\endcsname{\reviewed{1.79}}
\expandafter\def\csname GW230531_141100_PYCBCMASSTWO\endcsname{\reviewed{54.73}}
\expandafter\def\csname GW230601_224134_PYCBCMASSTWO\endcsname{\reviewed{86.22}}
\expandafter\def\csname GW230603_174756_PYCBCMASSTWO\endcsname{\reviewed{27.94}}
\expandafter\def\csname GW230605_065343_PYCBCMASSTWO\endcsname{\reviewed{16.24}}
\expandafter\def\csname GW230606_004305_PYCBCMASSTWO\endcsname{\reviewed{34.34}}
\expandafter\def\csname GW230606_024545_PYCBCMASSTWO\endcsname{\reviewed{39.60}}
\expandafter\def\csname GW230606_065320_PYCBCMASSTWO\endcsname{\reviewed{\text{--}}}
\expandafter\def\csname GW230608_205047_PYCBCMASSTWO\endcsname{\reviewed{\text{--}}}
\expandafter\def\csname GW230609_010824_PYCBCMASSTWO\endcsname{\reviewed{54.73}}
\expandafter\def\csname GW230609_064958_PYCBCMASSTWO\endcsname{\reviewed{39.60}}
\expandafter\def\csname GW230610_061439_PYCBCMASSTWO\endcsname{\reviewed{\text{--}}}
\expandafter\def\csname GW230615_160825_PYCBCMASSTWO\endcsname{\reviewed{\text{--}}}
\expandafter\def\csname GW230618_102550_PYCBCMASSTWO\endcsname{\reviewed{86.22}}
\expandafter\def\csname GW230624_113103_PYCBCMASSTWO\endcsname{\reviewed{19.16}}
\expandafter\def\csname GW230624_214944_PYCBCMASSTWO\endcsname{\reviewed{9.94}}
\expandafter\def\csname GW230625_211655_PYCBCMASSTWO\endcsname{\reviewed{42.21}}
\expandafter\def\csname GW230627_015337_PYCBCMASSTWO\endcsname{\reviewed{3.59}}
\expandafter\def\csname GW230628_231200_PYCBCMASSTWO\endcsname{\reviewed{29.12}}
\expandafter\def\csname GW230630_070659_PYCBCMASSTWO\endcsname{\reviewed{\text{--}}}
\expandafter\def\csname GW230630_125806_PYCBCMASSTWO\endcsname{\reviewed{69.64}}
\expandafter\def\csname GW230630_234532_PYCBCMASSTWO\endcsname{\reviewed{5.79}}
\expandafter\def\csname GW230702_162025_PYCBCMASSTWO\endcsname{\reviewed{\text{--}}}
\expandafter\def\csname GW230702_185453_PYCBCMASSTWO\endcsname{\reviewed{40.74}}
\expandafter\def\csname GW230704_021211_PYCBCMASSTWO\endcsname{\reviewed{36.72}}
\expandafter\def\csname GW230704_212616_PYCBCMASSTWO\endcsname{\reviewed{\text{--}}}
\expandafter\def\csname GW230706_104333_PYCBCMASSTWO\endcsname{\reviewed{16.90}}
\expandafter\def\csname GW230707_124047_PYCBCMASSTWO\endcsname{\reviewed{69.64}}
\expandafter\def\csname GW230708_053705_PYCBCMASSTWO\endcsname{\reviewed{36.72}}
\expandafter\def\csname GW230708_071859_PYCBCMASSTWO\endcsname{\reviewed{44.37}}
\expandafter\def\csname GW230708_230935_PYCBCMASSTWO\endcsname{\reviewed{69.64}}
\expandafter\def\csname GW230709_063445_PYCBCMASSTWO\endcsname{\reviewed{69.64}}
\expandafter\def\csname GW230709_122727_PYCBCMASSTWO\endcsname{\reviewed{69.64}}
\expandafter\def\csname GW230712_090405_PYCBCMASSTWO\endcsname{\reviewed{39.60}}
\expandafter\def\csname GW230717_102139_PYCBCMASSTWO\endcsname{\reviewed{30.75}}
\expandafter\def\csname GW230721_222634_PYCBCMASSTWO\endcsname{\reviewed{\text{--}}}
\expandafter\def\csname GW230723_084820_PYCBCMASSTWO\endcsname{\reviewed{\text{--}}}
\expandafter\def\csname GW230723_101834_PYCBCMASSTWO\endcsname{\reviewed{11.17}}
\expandafter\def\csname GW230726_002940_PYCBCMASSTWO\endcsname{\reviewed{34.34}}
\expandafter\def\csname GW230728_083628_PYCBCMASSTWO\endcsname{\reviewed{\text{--}}}
\expandafter\def\csname GW230729_082317_PYCBCMASSTWO\endcsname{\reviewed{9.05}}
\expandafter\def\csname GW230731_215307_PYCBCMASSTWO\endcsname{\reviewed{8.32}}
\expandafter\def\csname GW230803_033412_PYCBCMASSTWO\endcsname{\reviewed{54.73}}
\expandafter\def\csname GW230805_034249_PYCBCMASSTWO\endcsname{\reviewed{32.16}}
\expandafter\def\csname GW230806_204041_PYCBCMASSTWO\endcsname{\reviewed{69.64}}
\expandafter\def\csname GW230807_205045_PYCBCMASSTWO\endcsname{\reviewed{\text{--}}}
\expandafter\def\csname GW230811_032116_PYCBCMASSTWO\endcsname{\reviewed{32.16}}
\expandafter\def\csname GW230814_061920_PYCBCMASSTWO\endcsname{\reviewed{69.64}}
\expandafter\def\csname GW230814_230901_PYCBCMASSTWO\endcsname{\reviewed{23.61}}
\expandafter\def\csname GW230817_212349_PYCBCMASSTWO\endcsname{\reviewed{39.60}}
\expandafter\def\csname GW230819_171910_PYCBCMASSTWO\endcsname{\reviewed{45.39}}
\expandafter\def\csname GW230820_212515_PYCBCMASSTWO\endcsname{\reviewed{86.22}}
\expandafter\def\csname GW230822_230337_PYCBCMASSTWO\endcsname{\reviewed{69.64}}
\expandafter\def\csname GW230823_142524_PYCBCMASSTWO\endcsname{\reviewed{44.37}}
\expandafter\def\csname GW230824_033047_PYCBCMASSTWO\endcsname{\reviewed{69.64}}
\expandafter\def\csname GW230824_135331_PYCBCMASSTWO\endcsname{\reviewed{\text{--}}}
\expandafter\def\csname GW230825_041334_PYCBCMASSTWO\endcsname{\reviewed{42.21}}
\expandafter\def\csname GW230830_064744_PYCBCMASSTWO\endcsname{\reviewed{\text{--}}}
\expandafter\def\csname GW230831_015414_PYCBCMASSTWO\endcsname{\reviewed{54.73}}
\expandafter\def\csname GW230831_134621_PYCBCMASSTWO\endcsname{\reviewed{10.14}}
\expandafter\def\csname GW230902_122814_PYCBCMASSTWO\endcsname{\reviewed{\text{--}}}
\expandafter\def\csname GW230902_150325_PYCBCMASSTWO\endcsname{\reviewed{\text{--}}}
\expandafter\def\csname GW230902_172430_PYCBCMASSTWO\endcsname{\reviewed{9.72}}
\expandafter\def\csname GW230902_224555_PYCBCMASSTWO\endcsname{\reviewed{69.64}}
\expandafter\def\csname GW230904_051013_PYCBCMASSTWO\endcsname{\reviewed{7.75}}
\expandafter\def\csname GW230904_152545_PYCBCMASSTWO\endcsname{\reviewed{2.35}}
\expandafter\def\csname GW230911_195324_PYCBCMASSTWO\endcsname{\reviewed{29.67}}
\expandafter\def\csname GW230914_111401_PYCBCMASSTWO\endcsname{\reviewed{69.64}}
\expandafter\def\csname GW230919_215712_PYCBCMASSTWO\endcsname{\reviewed{27.07}}
\expandafter\def\csname GW230920_064709_PYCBCMASSTWO\endcsname{\reviewed{4.38}}
\expandafter\def\csname GW230920_071124_PYCBCMASSTWO\endcsname{\reviewed{39.60}}
\expandafter\def\csname GW230922_020344_PYCBCMASSTWO\endcsname{\reviewed{39.60}}
\expandafter\def\csname GW230922_040658_PYCBCMASSTWO\endcsname{\reviewed{61.73}}
\expandafter\def\csname GW230924_124453_PYCBCMASSTWO\endcsname{\reviewed{34.34}}
\expandafter\def\csname GW230925_143957_PYCBCMASSTWO\endcsname{\reviewed{\text{--}}}
\expandafter\def\csname GW230927_043729_PYCBCMASSTWO\endcsname{\reviewed{44.37}}
\expandafter\def\csname GW230927_153832_PYCBCMASSTWO\endcsname{\reviewed{20.35}}
\expandafter\def\csname GW230928_215827_PYCBCMASSTWO\endcsname{\reviewed{52.40}}
\expandafter\def\csname GW230930_110730_PYCBCMASSTWO\endcsname{\reviewed{44.37}}
\expandafter\def\csname GW231001_140220_PYCBCMASSTWO\endcsname{\reviewed{69.64}}
\expandafter\def\csname GW231002_143916_PYCBCMASSTWO\endcsname{\reviewed{101.50}}
\expandafter\def\csname GW231004_232346_PYCBCMASSTWO\endcsname{\reviewed{\text{--}}}
\expandafter\def\csname GW231005_021030_PYCBCMASSTWO\endcsname{\reviewed{101.50}}
\expandafter\def\csname GW231005_091549_PYCBCMASSTWO\endcsname{\reviewed{32.16}}
\expandafter\def\csname GW231005_144455_PYCBCMASSTWO\endcsname{\reviewed{54.73}}
\expandafter\def\csname GW231007_134720_PYCBCMASSTWO\endcsname{\reviewed{\text{--}}}
\expandafter\def\csname GW231008_142521_PYCBCMASSTWO\endcsname{\reviewed{54.73}}
\expandafter\def\csname GW231013_135504_PYCBCMASSTWO\endcsname{\reviewed{4.65}}
\expandafter\def\csname GW231014_040532_PYCBCMASSTWO\endcsname{\reviewed{19.84}}
\expandafter\def\csname GW231018_233037_PYCBCMASSTWO\endcsname{\reviewed{8.49}}
\expandafter\def\csname GW231020_142947_PYCBCMASSTWO\endcsname{\reviewed{10.15}}
\expandafter\def\csname GW231024_023603_PYCBCMASSTWO\endcsname{\reviewed{\text{--}}}
\expandafter\def\csname GW231025_142306_PYCBCMASSTWO\endcsname{\reviewed{\text{--}}}
\expandafter\def\csname GW231026_130704_PYCBCMASSTWO\endcsname{\reviewed{44.37}}
\expandafter\def\csname GW231028_153006_PYCBCMASSTWO\endcsname{\reviewed{115.71}}
\expandafter\def\csname GW231029_111508_PYCBCMASSTWO\endcsname{\reviewed{\text{--}}}
\expandafter\def\csname GW231102_052214_PYCBCMASSTWO\endcsname{\reviewed{\text{--}}}
\expandafter\def\csname GW231102_071736_PYCBCMASSTWO\endcsname{\reviewed{1.37}}
\expandafter\def\csname GW231102_232433_PYCBCMASSTWO\endcsname{\reviewed{\text{--}}}
\expandafter\def\csname GW231104_133418_PYCBCMASSTWO\endcsname{\reviewed{11.35}}
\expandafter\def\csname GW231108_125142_PYCBCMASSTWO\endcsname{\reviewed{18.86}}
\expandafter\def\csname GW231110_040320_PYCBCMASSTWO\endcsname{\reviewed{17.14}}
\expandafter\def\csname GW231113_062050_PYCBCMASSTWO\endcsname{\reviewed{69.64}}
\expandafter\def\csname GW231113_112825_PYCBCMASSTWO\endcsname{\reviewed{\text{--}}}
\expandafter\def\csname GW231113_122623_PYCBCMASSTWO\endcsname{\reviewed{50.23}}
\expandafter\def\csname GW231113_150041_PYCBCMASSTWO\endcsname{\reviewed{69.64}}
\expandafter\def\csname GW231113_200417_PYCBCMASSTWO\endcsname{\reviewed{9.08}}
\expandafter\def\csname GW231114_043211_PYCBCMASSTWO\endcsname{\reviewed{15.31}}
\expandafter\def\csname GW231118_005626_PYCBCMASSTWO\endcsname{\reviewed{14.05}}
\expandafter\def\csname GW231118_071402_PYCBCMASSTWO\endcsname{\reviewed{54.73}}
\expandafter\def\csname GW231118_090602_PYCBCMASSTWO\endcsname{\reviewed{6.77}}
\expandafter\def\csname GW231119_075248_PYCBCMASSTWO\endcsname{\reviewed{69.64}}
\expandafter\def\csname GW231120_022103_PYCBCMASSTWO\endcsname{\reviewed{8.24}}
\expandafter\def\csname GW231123_135430_PYCBCMASSTWO\endcsname{\reviewed{95.71}}
\expandafter\def\csname GW231126_010928_PYCBCMASSTWO\endcsname{\reviewed{34.34}}
\expandafter\def\csname GW231127_061546_PYCBCMASSTWO\endcsname{\reviewed{44.37}}
\expandafter\def\csname GW231127_165300_PYCBCMASSTWO\endcsname{\reviewed{54.73}}
\expandafter\def\csname GW231129_081745_PYCBCMASSTWO\endcsname{\reviewed{54.73}}
\expandafter\def\csname GW231204_090648_PYCBCMASSTWO\endcsname{\reviewed{\text{--}}}
\expandafter\def\csname GW231206_010629_PYCBCMASSTWO\endcsname{\reviewed{42.21}}
\expandafter\def\csname GW231206_233134_PYCBCMASSTWO\endcsname{\reviewed{39.60}}
\expandafter\def\csname GW231206_233901_PYCBCMASSTWO\endcsname{\reviewed{39.60}}
\expandafter\def\csname GW231213_111417_PYCBCMASSTWO\endcsname{\reviewed{44.37}}
\expandafter\def\csname GW231220_173406_PYCBCMASSTWO\endcsname{\reviewed{69.64}}
\expandafter\def\csname GW231221_135041_PYCBCMASSTWO\endcsname{\reviewed{52.40}}
\expandafter\def\csname GW231223_032836_PYCBCMASSTWO\endcsname{\reviewed{69.64}}
\expandafter\def\csname GW231223_075055_PYCBCMASSTWO\endcsname{\reviewed{6.52}}
\expandafter\def\csname GW231223_202619_PYCBCMASSTWO\endcsname{\reviewed{10.60}}
\expandafter\def\csname GW231224_024321_PYCBCMASSTWO\endcsname{\reviewed{8.47}}
\expandafter\def\csname GW231226_101520_PYCBCMASSTWO\endcsname{\reviewed{30.38}}
\expandafter\def\csname GW231230_170116_PYCBCMASSTWO\endcsname{\reviewed{\text{--}}}
\expandafter\def\csname GW231231_120147_PYCBCMASSTWO\endcsname{\reviewed{54.73}}
\expandafter\def\csname GW231231_154016_PYCBCMASSTWO\endcsname{\reviewed{19.02}}
\expandafter\def\csname GW240104_164932_PYCBCMASSTWO\endcsname{\reviewed{37.12}}
\expandafter\def\csname GW240105_151143_PYCBCMASSTWO\endcsname{\reviewed{1.04}}
\expandafter\def\csname GW240107_013215_PYCBCMASSTWO\endcsname{\reviewed{54.73}}
\expandafter\def\csname GW240109_050431_PYCBCMASSTWO\endcsname{\reviewed{27.97}}

\expandafter\def\csname GW230517_044807_PYCBCMASSRATIO\endcsname{\reviewed{\text{--}}}
\expandafter\def\csname GW230518_125908_PYCBCMASSRATIO\endcsname{\reviewed{0.18}}
\expandafter\def\csname GW230528_145129_PYCBCMASSRATIO\endcsname{\reviewed{\text{--}}}
\expandafter\def\csname GW230529_181500_PYCBCMASSRATIO\endcsname{\reviewed{0.58}}
\expandafter\def\csname GW230531_141100_PYCBCMASSRATIO\endcsname{\reviewed{0.87}}
\expandafter\def\csname GW230601_224134_PYCBCMASSRATIO\endcsname{\reviewed{0.91}}
\expandafter\def\csname GW230603_174756_PYCBCMASSRATIO\endcsname{\reviewed{0.80}}
\expandafter\def\csname GW230605_065343_PYCBCMASSRATIO\endcsname{\reviewed{0.91}}
\expandafter\def\csname GW230606_004305_PYCBCMASSRATIO\endcsname{\reviewed{0.55}}
\expandafter\def\csname GW230606_024545_PYCBCMASSRATIO\endcsname{\reviewed{0.79}}
\expandafter\def\csname GW230606_065320_PYCBCMASSRATIO\endcsname{\reviewed{\text{--}}}
\expandafter\def\csname GW230608_205047_PYCBCMASSRATIO\endcsname{\reviewed{\text{--}}}
\expandafter\def\csname GW230609_010824_PYCBCMASSRATIO\endcsname{\reviewed{0.87}}
\expandafter\def\csname GW230609_064958_PYCBCMASSRATIO\endcsname{\reviewed{0.79}}
\expandafter\def\csname GW230610_061439_PYCBCMASSRATIO\endcsname{\reviewed{\text{--}}}
\expandafter\def\csname GW230615_160825_PYCBCMASSRATIO\endcsname{\reviewed{\text{--}}}
\expandafter\def\csname GW230618_102550_PYCBCMASSRATIO\endcsname{\reviewed{0.91}}
\expandafter\def\csname GW230624_113103_PYCBCMASSRATIO\endcsname{\reviewed{0.51}}
\expandafter\def\csname GW230624_214944_PYCBCMASSRATIO\endcsname{\reviewed{0.31}}
\expandafter\def\csname GW230625_211655_PYCBCMASSRATIO\endcsname{\reviewed{0.60}}
\expandafter\def\csname GW230627_015337_PYCBCMASSRATIO\endcsname{\reviewed{0.21}}
\expandafter\def\csname GW230628_231200_PYCBCMASSRATIO\endcsname{\reviewed{0.62}}
\expandafter\def\csname GW230630_070659_PYCBCMASSRATIO\endcsname{\reviewed{\text{--}}}
\expandafter\def\csname GW230630_125806_PYCBCMASSRATIO\endcsname{\reviewed{0.94}}
\expandafter\def\csname GW230630_234532_PYCBCMASSRATIO\endcsname{\reviewed{0.32}}
\expandafter\def\csname GW230702_162025_PYCBCMASSRATIO\endcsname{\reviewed{\text{--}}}
\expandafter\def\csname GW230702_185453_PYCBCMASSRATIO\endcsname{\reviewed{0.73}}
\expandafter\def\csname GW230704_021211_PYCBCMASSRATIO\endcsname{\reviewed{0.84}}
\expandafter\def\csname GW230704_212616_PYCBCMASSRATIO\endcsname{\reviewed{\text{--}}}
\expandafter\def\csname GW230706_104333_PYCBCMASSRATIO\endcsname{\reviewed{0.91}}
\expandafter\def\csname GW230707_124047_PYCBCMASSRATIO\endcsname{\reviewed{0.94}}
\expandafter\def\csname GW230708_053705_PYCBCMASSRATIO\endcsname{\reviewed{0.84}}
\expandafter\def\csname GW230708_071859_PYCBCMASSRATIO\endcsname{\reviewed{0.71}}
\expandafter\def\csname GW230708_230935_PYCBCMASSRATIO\endcsname{\reviewed{0.94}}
\expandafter\def\csname GW230709_063445_PYCBCMASSRATIO\endcsname{\reviewed{0.94}}
\expandafter\def\csname GW230709_122727_PYCBCMASSRATIO\endcsname{\reviewed{0.94}}
\expandafter\def\csname GW230712_090405_PYCBCMASSRATIO\endcsname{\reviewed{0.79}}
\expandafter\def\csname GW230717_102139_PYCBCMASSRATIO\endcsname{\reviewed{0.70}}
\expandafter\def\csname GW230721_222634_PYCBCMASSRATIO\endcsname{\reviewed{\text{--}}}
\expandafter\def\csname GW230723_084820_PYCBCMASSRATIO\endcsname{\reviewed{\text{--}}}
\expandafter\def\csname GW230723_101834_PYCBCMASSRATIO\endcsname{\reviewed{0.42}}
\expandafter\def\csname GW230726_002940_PYCBCMASSRATIO\endcsname{\reviewed{0.87}}
\expandafter\def\csname GW230728_083628_PYCBCMASSRATIO\endcsname{\reviewed{\text{--}}}
\expandafter\def\csname GW230729_082317_PYCBCMASSRATIO\endcsname{\reviewed{0.51}}
\expandafter\def\csname GW230731_215307_PYCBCMASSRATIO\endcsname{\reviewed{0.58}}
\expandafter\def\csname GW230803_033412_PYCBCMASSRATIO\endcsname{\reviewed{0.87}}
\expandafter\def\csname GW230805_034249_PYCBCMASSRATIO\endcsname{\reviewed{0.69}}
\expandafter\def\csname GW230806_204041_PYCBCMASSRATIO\endcsname{\reviewed{0.94}}
\expandafter\def\csname GW230807_205045_PYCBCMASSRATIO\endcsname{\reviewed{\text{--}}}
\expandafter\def\csname GW230811_032116_PYCBCMASSRATIO\endcsname{\reviewed{0.69}}
\expandafter\def\csname GW230814_061920_PYCBCMASSRATIO\endcsname{\reviewed{0.94}}
\expandafter\def\csname GW230814_230901_PYCBCMASSRATIO\endcsname{\reviewed{0.56}}
\expandafter\def\csname GW230817_212349_PYCBCMASSRATIO\endcsname{\reviewed{0.79}}
\expandafter\def\csname GW230819_171910_PYCBCMASSRATIO\endcsname{\reviewed{0.38}}
\expandafter\def\csname GW230820_212515_PYCBCMASSRATIO\endcsname{\reviewed{0.91}}
\expandafter\def\csname GW230822_230337_PYCBCMASSRATIO\endcsname{\reviewed{0.94}}
\expandafter\def\csname GW230823_142524_PYCBCMASSRATIO\endcsname{\reviewed{0.71}}
\expandafter\def\csname GW230824_033047_PYCBCMASSRATIO\endcsname{\reviewed{0.94}}
\expandafter\def\csname GW230824_135331_PYCBCMASSRATIO\endcsname{\reviewed{\text{--}}}
\expandafter\def\csname GW230825_041334_PYCBCMASSRATIO\endcsname{\reviewed{0.60}}
\expandafter\def\csname GW230830_064744_PYCBCMASSRATIO\endcsname{\reviewed{\text{--}}}
\expandafter\def\csname GW230831_015414_PYCBCMASSRATIO\endcsname{\reviewed{0.87}}
\expandafter\def\csname GW230831_134621_PYCBCMASSRATIO\endcsname{\reviewed{0.70}}
\expandafter\def\csname GW230902_122814_PYCBCMASSRATIO\endcsname{\reviewed{\text{--}}}
\expandafter\def\csname GW230902_150325_PYCBCMASSRATIO\endcsname{\reviewed{\text{--}}}
\expandafter\def\csname GW230902_172430_PYCBCMASSRATIO\endcsname{\reviewed{0.62}}
\expandafter\def\csname GW230902_224555_PYCBCMASSRATIO\endcsname{\reviewed{0.94}}
\expandafter\def\csname GW230904_051013_PYCBCMASSRATIO\endcsname{\reviewed{0.56}}
\expandafter\def\csname GW230904_152545_PYCBCMASSRATIO\endcsname{\reviewed{0.52}}
\expandafter\def\csname GW230911_195324_PYCBCMASSRATIO\endcsname{\reviewed{0.79}}
\expandafter\def\csname GW230914_111401_PYCBCMASSRATIO\endcsname{\reviewed{0.94}}
\expandafter\def\csname GW230919_215712_PYCBCMASSRATIO\endcsname{\reviewed{0.79}}
\expandafter\def\csname GW230920_064709_PYCBCMASSRATIO\endcsname{\reviewed{0.80}}
\expandafter\def\csname GW230920_071124_PYCBCMASSRATIO\endcsname{\reviewed{0.79}}
\expandafter\def\csname GW230922_020344_PYCBCMASSRATIO\endcsname{\reviewed{0.79}}
\expandafter\def\csname GW230922_040658_PYCBCMASSRATIO\endcsname{\reviewed{0.42}}
\expandafter\def\csname GW230924_124453_PYCBCMASSRATIO\endcsname{\reviewed{0.87}}
\expandafter\def\csname GW230925_143957_PYCBCMASSRATIO\endcsname{\reviewed{\text{--}}}
\expandafter\def\csname GW230927_043729_PYCBCMASSRATIO\endcsname{\reviewed{0.71}}
\expandafter\def\csname GW230927_153832_PYCBCMASSRATIO\endcsname{\reviewed{0.74}}
\expandafter\def\csname GW230928_215827_PYCBCMASSRATIO\endcsname{\reviewed{0.59}}
\expandafter\def\csname GW230930_110730_PYCBCMASSRATIO\endcsname{\reviewed{0.71}}
\expandafter\def\csname GW231001_140220_PYCBCMASSRATIO\endcsname{\reviewed{0.94}}
\expandafter\def\csname GW231002_143916_PYCBCMASSRATIO\endcsname{\reviewed{0.64}}
\expandafter\def\csname GW231004_232346_PYCBCMASSRATIO\endcsname{\reviewed{\text{--}}}
\expandafter\def\csname GW231005_021030_PYCBCMASSRATIO\endcsname{\reviewed{0.64}}
\expandafter\def\csname GW231005_091549_PYCBCMASSRATIO\endcsname{\reviewed{0.69}}
\expandafter\def\csname GW231005_144455_PYCBCMASSRATIO\endcsname{\reviewed{0.87}}
\expandafter\def\csname GW231007_134720_PYCBCMASSRATIO\endcsname{\reviewed{\text{--}}}
\expandafter\def\csname GW231008_142521_PYCBCMASSRATIO\endcsname{\reviewed{0.87}}
\expandafter\def\csname GW231013_135504_PYCBCMASSRATIO\endcsname{\reviewed{0.89}}
\expandafter\def\csname GW231014_040532_PYCBCMASSRATIO\endcsname{\reviewed{0.72}}
\expandafter\def\csname GW231018_233037_PYCBCMASSRATIO\endcsname{\reviewed{0.52}}
\expandafter\def\csname GW231020_142947_PYCBCMASSRATIO\endcsname{\reviewed{0.78}}
\expandafter\def\csname GW231024_023603_PYCBCMASSRATIO\endcsname{\reviewed{\text{--}}}
\expandafter\def\csname GW231025_142306_PYCBCMASSRATIO\endcsname{\reviewed{\text{--}}}
\expandafter\def\csname GW231026_130704_PYCBCMASSRATIO\endcsname{\reviewed{0.71}}
\expandafter\def\csname GW231028_153006_PYCBCMASSRATIO\endcsname{\reviewed{0.68}}
\expandafter\def\csname GW231029_111508_PYCBCMASSRATIO\endcsname{\reviewed{\text{--}}}
\expandafter\def\csname GW231102_052214_PYCBCMASSRATIO\endcsname{\reviewed{\text{--}}}
\expandafter\def\csname GW231102_071736_PYCBCMASSRATIO\endcsname{\reviewed{0.01}}
\expandafter\def\csname GW231102_232433_PYCBCMASSRATIO\endcsname{\reviewed{\text{--}}}
\expandafter\def\csname GW231104_133418_PYCBCMASSRATIO\endcsname{\reviewed{0.76}}
\expandafter\def\csname GW231108_125142_PYCBCMASSRATIO\endcsname{\reviewed{0.44}}
\expandafter\def\csname GW231110_040320_PYCBCMASSRATIO\endcsname{\reviewed{0.66}}
\expandafter\def\csname GW231113_062050_PYCBCMASSRATIO\endcsname{\reviewed{0.94}}
\expandafter\def\csname GW231113_112825_PYCBCMASSRATIO\endcsname{\reviewed{\text{--}}}
\expandafter\def\csname GW231113_122623_PYCBCMASSRATIO\endcsname{\reviewed{0.92}}
\expandafter\def\csname GW231113_150041_PYCBCMASSRATIO\endcsname{\reviewed{0.94}}
\expandafter\def\csname GW231113_200417_PYCBCMASSRATIO\endcsname{\reviewed{0.64}}
\expandafter\def\csname GW231114_043211_PYCBCMASSRATIO\endcsname{\reviewed{0.81}}
\expandafter\def\csname GW231118_005626_PYCBCMASSRATIO\endcsname{\reviewed{0.50}}
\expandafter\def\csname GW231118_071402_PYCBCMASSRATIO\endcsname{\reviewed{0.87}}
\expandafter\def\csname GW231118_090602_PYCBCMASSRATIO\endcsname{\reviewed{0.29}}
\expandafter\def\csname GW231119_075248_PYCBCMASSRATIO\endcsname{\reviewed{0.94}}
\expandafter\def\csname GW231120_022103_PYCBCMASSRATIO\endcsname{\reviewed{0.62}}
\expandafter\def\csname GW231123_135430_PYCBCMASSRATIO\endcsname{\reviewed{0.43}}
\expandafter\def\csname GW231126_010928_PYCBCMASSRATIO\endcsname{\reviewed{0.55}}
\expandafter\def\csname GW231127_061546_PYCBCMASSRATIO\endcsname{\reviewed{0.71}}
\expandafter\def\csname GW231127_165300_PYCBCMASSRATIO\endcsname{\reviewed{0.87}}
\expandafter\def\csname GW231129_081745_PYCBCMASSRATIO\endcsname{\reviewed{0.87}}
\expandafter\def\csname GW231204_090648_PYCBCMASSRATIO\endcsname{\reviewed{\text{--}}}
\expandafter\def\csname GW231206_010629_PYCBCMASSRATIO\endcsname{\reviewed{0.60}}
\expandafter\def\csname GW231206_233134_PYCBCMASSRATIO\endcsname{\reviewed{0.79}}
\expandafter\def\csname GW231206_233901_PYCBCMASSRATIO\endcsname{\reviewed{0.79}}
\expandafter\def\csname GW231213_111417_PYCBCMASSRATIO\endcsname{\reviewed{0.71}}
\expandafter\def\csname GW231220_173406_PYCBCMASSRATIO\endcsname{\reviewed{0.94}}
\expandafter\def\csname GW231221_135041_PYCBCMASSRATIO\endcsname{\reviewed{0.59}}
\expandafter\def\csname GW231223_032836_PYCBCMASSRATIO\endcsname{\reviewed{0.94}}
\expandafter\def\csname GW231223_075055_PYCBCMASSRATIO\endcsname{\reviewed{0.35}}
\expandafter\def\csname GW231223_202619_PYCBCMASSRATIO\endcsname{\reviewed{0.83}}
\expandafter\def\csname GW231224_024321_PYCBCMASSRATIO\endcsname{\reviewed{0.75}}
\expandafter\def\csname GW231226_101520_PYCBCMASSRATIO\endcsname{\reviewed{0.66}}
\expandafter\def\csname GW231230_170116_PYCBCMASSRATIO\endcsname{\reviewed{\text{--}}}
\expandafter\def\csname GW231231_120147_PYCBCMASSRATIO\endcsname{\reviewed{0.87}}
\expandafter\def\csname GW231231_154016_PYCBCMASSRATIO\endcsname{\reviewed{0.65}}
\expandafter\def\csname GW240104_164932_PYCBCMASSRATIO\endcsname{\reviewed{0.88}}
\expandafter\def\csname GW240105_151143_PYCBCMASSRATIO\endcsname{\reviewed{0.01}}
\expandafter\def\csname GW240107_013215_PYCBCMASSRATIO\endcsname{\reviewed{0.87}}
\expandafter\def\csname GW240109_050431_PYCBCMASSRATIO\endcsname{\reviewed{0.79}}

\expandafter\def\csname GW230517_044807_PYCBCCHIRPMASS\endcsname{\reviewed{\text{--}}}
\expandafter\def\csname GW230518_125908_PYCBCCHIRPMASS\endcsname{\reviewed{2.94}}
\expandafter\def\csname GW230528_145129_PYCBCCHIRPMASS\endcsname{\reviewed{\text{--}}}
\expandafter\def\csname GW230529_181500_PYCBCCHIRPMASS\endcsname{\reviewed{2.02}}
\expandafter\def\csname GW230531_141100_PYCBCCHIRPMASS\endcsname{\reviewed{51.16}}
\expandafter\def\csname GW230601_224134_PYCBCCHIRPMASS\endcsname{\reviewed{78.74}}
\expandafter\def\csname GW230603_174756_PYCBCCHIRPMASS\endcsname{\reviewed{27.17}}
\expandafter\def\csname GW230605_065343_PYCBCCHIRPMASS\endcsname{\reviewed{14.79}}
\expandafter\def\csname GW230606_004305_PYCBCCHIRPMASS\endcsname{\reviewed{40.01}}
\expandafter\def\csname GW230606_024545_PYCBCCHIRPMASS\endcsname{\reviewed{38.70}}
\expandafter\def\csname GW230606_065320_PYCBCCHIRPMASS\endcsname{\reviewed{\text{--}}}
\expandafter\def\csname GW230608_205047_PYCBCCHIRPMASS\endcsname{\reviewed{\text{--}}}
\expandafter\def\csname GW230609_010824_PYCBCCHIRPMASS\endcsname{\reviewed{51.16}}
\expandafter\def\csname GW230609_064958_PYCBCCHIRPMASS\endcsname{\reviewed{38.70}}
\expandafter\def\csname GW230610_061439_PYCBCCHIRPMASS\endcsname{\reviewed{\text{--}}}
\expandafter\def\csname GW230615_160825_PYCBCCHIRPMASS\endcsname{\reviewed{\text{--}}}
\expandafter\def\csname GW230618_102550_PYCBCCHIRPMASS\endcsname{\reviewed{78.74}}
\expandafter\def\csname GW230624_113103_PYCBCCHIRPMASS\endcsname{\reviewed{23.05}}
\expandafter\def\csname GW230624_214944_PYCBCCHIRPMASS\endcsname{\reviewed{14.95}}
\expandafter\def\csname GW230625_211655_PYCBCCHIRPMASS\endcsname{\reviewed{47.24}}
\expandafter\def\csname GW230627_015337_PYCBCCHIRPMASS\endcsname{\reviewed{6.45}}
\expandafter\def\csname GW230628_231200_PYCBCCHIRPMASS\endcsname{\reviewed{31.98}}
\expandafter\def\csname GW230630_070659_PYCBCCHIRPMASS\endcsname{\reviewed{\text{--}}}
\expandafter\def\csname GW230630_125806_PYCBCCHIRPMASS\endcsname{\reviewed{62.61}}
\expandafter\def\csname GW230630_234532_PYCBCCHIRPMASS\endcsname{\reviewed{8.59}}
\expandafter\def\csname GW230702_162025_PYCBCCHIRPMASS\endcsname{\reviewed{\text{--}}}
\expandafter\def\csname GW230702_185453_PYCBCCHIRPMASS\endcsname{\reviewed{41.45}}
\expandafter\def\csname GW230704_021211_PYCBCCHIRPMASS\endcsname{\reviewed{34.87}}
\expandafter\def\csname GW230704_212616_PYCBCCHIRPMASS\endcsname{\reviewed{\text{--}}}
\expandafter\def\csname GW230706_104333_PYCBCCHIRPMASS\endcsname{\reviewed{15.45}}
\expandafter\def\csname GW230707_124047_PYCBCCHIRPMASS\endcsname{\reviewed{62.61}}
\expandafter\def\csname GW230708_053705_PYCBCCHIRPMASS\endcsname{\reviewed{34.87}}
\expandafter\def\csname GW230708_071859_PYCBCCHIRPMASS\endcsname{\reviewed{45.67}}
\expandafter\def\csname GW230708_230935_PYCBCCHIRPMASS\endcsname{\reviewed{62.61}}
\expandafter\def\csname GW230709_063445_PYCBCCHIRPMASS\endcsname{\reviewed{62.61}}
\expandafter\def\csname GW230709_122727_PYCBCCHIRPMASS\endcsname{\reviewed{62.61}}
\expandafter\def\csname GW230712_090405_PYCBCCHIRPMASS\endcsname{\reviewed{38.70}}
\expandafter\def\csname GW230717_102139_PYCBCCHIRPMASS\endcsname{\reviewed{31.79}}
\expandafter\def\csname GW230721_222634_PYCBCCHIRPMASS\endcsname{\reviewed{\text{--}}}
\expandafter\def\csname GW230723_084820_PYCBCCHIRPMASS\endcsname{\reviewed{\text{--}}}
\expandafter\def\csname GW230723_101834_PYCBCCHIRPMASS\endcsname{\reviewed{14.77}}
\expandafter\def\csname GW230726_002940_PYCBCCHIRPMASS\endcsname{\reviewed{32.04}}
\expandafter\def\csname GW230728_083628_PYCBCCHIRPMASS\endcsname{\reviewed{\text{--}}}
\expandafter\def\csname GW230729_082317_PYCBCCHIRPMASS\endcsname{\reviewed{10.92}}
\expandafter\def\csname GW230731_215307_PYCBCCHIRPMASS\endcsname{\reviewed{9.43}}
\expandafter\def\csname GW230803_033412_PYCBCCHIRPMASS\endcsname{\reviewed{51.16}}
\expandafter\def\csname GW230805_034249_PYCBCCHIRPMASS\endcsname{\reviewed{33.55}}
\expandafter\def\csname GW230806_204041_PYCBCCHIRPMASS\endcsname{\reviewed{62.61}}
\expandafter\def\csname GW230807_205045_PYCBCCHIRPMASS\endcsname{\reviewed{\text{--}}}
\expandafter\def\csname GW230811_032116_PYCBCCHIRPMASS\endcsname{\reviewed{33.55}}
\expandafter\def\csname GW230814_061920_PYCBCCHIRPMASS\endcsname{\reviewed{62.61}}
\expandafter\def\csname GW230814_230901_PYCBCCHIRPMASS\endcsname{\reviewed{27.25}}
\expandafter\def\csname GW230817_212349_PYCBCCHIRPMASS\endcsname{\reviewed{38.70}}
\expandafter\def\csname GW230819_171910_PYCBCCHIRPMASS\endcsname{\reviewed{63.02}}
\expandafter\def\csname GW230820_212515_PYCBCCHIRPMASS\endcsname{\reviewed{78.74}}
\expandafter\def\csname GW230822_230337_PYCBCCHIRPMASS\endcsname{\reviewed{62.61}}
\expandafter\def\csname GW230823_142524_PYCBCCHIRPMASS\endcsname{\reviewed{45.67}}
\expandafter\def\csname GW230824_033047_PYCBCCHIRPMASS\endcsname{\reviewed{62.61}}
\expandafter\def\csname GW230824_135331_PYCBCCHIRPMASS\endcsname{\reviewed{\text{--}}}
\expandafter\def\csname GW230825_041334_PYCBCCHIRPMASS\endcsname{\reviewed{47.24}}
\expandafter\def\csname GW230830_064744_PYCBCCHIRPMASS\endcsname{\reviewed{\text{--}}}
\expandafter\def\csname GW230831_015414_PYCBCCHIRPMASS\endcsname{\reviewed{51.16}}
\expandafter\def\csname GW230831_134621_PYCBCCHIRPMASS\endcsname{\reviewed{10.49}}
\expandafter\def\csname GW230902_122814_PYCBCCHIRPMASS\endcsname{\reviewed{\text{--}}}
\expandafter\def\csname GW230902_150325_PYCBCCHIRPMASS\endcsname{\reviewed{\text{--}}}
\expandafter\def\csname GW230902_172430_PYCBCCHIRPMASS\endcsname{\reviewed{10.71}}
\expandafter\def\csname GW230902_224555_PYCBCCHIRPMASS\endcsname{\reviewed{62.61}}
\expandafter\def\csname GW230904_051013_PYCBCCHIRPMASS\endcsname{\reviewed{8.96}}
\expandafter\def\csname GW230904_152545_PYCBCCHIRPMASS\endcsname{\reviewed{2.81}}
\expandafter\def\csname GW230911_195324_PYCBCCHIRPMASS\endcsname{\reviewed{29.09}}
\expandafter\def\csname GW230914_111401_PYCBCCHIRPMASS\endcsname{\reviewed{62.61}}
\expandafter\def\csname GW230919_215712_PYCBCCHIRPMASS\endcsname{\reviewed{26.54}}
\expandafter\def\csname GW230920_064709_PYCBCCHIRPMASS\endcsname{\reviewed{4.27}}
\expandafter\def\csname GW230920_071124_PYCBCCHIRPMASS\endcsname{\reviewed{38.70}}
\expandafter\def\csname GW230922_020344_PYCBCCHIRPMASS\endcsname{\reviewed{38.70}}
\expandafter\def\csname GW230922_040658_PYCBCCHIRPMASS\endcsname{\reviewed{81.31}}
\expandafter\def\csname GW230924_124453_PYCBCCHIRPMASS\endcsname{\reviewed{32.04}}
\expandafter\def\csname GW230925_143957_PYCBCCHIRPMASS\endcsname{\reviewed{\text{--}}}
\expandafter\def\csname GW230927_043729_PYCBCCHIRPMASS\endcsname{\reviewed{45.67}}
\expandafter\def\csname GW230927_153832_PYCBCCHIRPMASS\endcsname{\reviewed{20.54}}
\expandafter\def\csname GW230928_215827_PYCBCCHIRPMASS\endcsname{\reviewed{59.02}}
\expandafter\def\csname GW230930_110730_PYCBCCHIRPMASS\endcsname{\reviewed{45.67}}
\expandafter\def\csname GW231001_140220_PYCBCCHIRPMASS\endcsname{\reviewed{62.61}}
\expandafter\def\csname GW231002_143916_PYCBCCHIRPMASS\endcsname{\reviewed{109.61}}
\expandafter\def\csname GW231004_232346_PYCBCCHIRPMASS\endcsname{\reviewed{\text{--}}}
\expandafter\def\csname GW231005_021030_PYCBCCHIRPMASS\endcsname{\reviewed{109.61}}
\expandafter\def\csname GW231005_091549_PYCBCCHIRPMASS\endcsname{\reviewed{33.55}}
\expandafter\def\csname GW231005_144455_PYCBCCHIRPMASS\endcsname{\reviewed{51.16}}
\expandafter\def\csname GW231007_134720_PYCBCCHIRPMASS\endcsname{\reviewed{\text{--}}}
\expandafter\def\csname GW231008_142521_PYCBCCHIRPMASS\endcsname{\reviewed{51.16}}
\expandafter\def\csname GW231013_135504_PYCBCCHIRPMASS\endcsname{\reviewed{4.30}}
\expandafter\def\csname GW231014_040532_PYCBCCHIRPMASS\endcsname{\reviewed{20.25}}
\expandafter\def\csname GW231018_233037_PYCBCCHIRPMASS\endcsname{\reviewed{10.16}}
\expandafter\def\csname GW231020_142947_PYCBCCHIRPMASS\endcsname{\reviewed{9.99}}
\expandafter\def\csname GW231024_023603_PYCBCCHIRPMASS\endcsname{\reviewed{\text{--}}}
\expandafter\def\csname GW231025_142306_PYCBCCHIRPMASS\endcsname{\reviewed{\text{--}}}
\expandafter\def\csname GW231026_130704_PYCBCCHIRPMASS\endcsname{\reviewed{45.67}}
\expandafter\def\csname GW231028_153006_PYCBCCHIRPMASS\endcsname{\reviewed{121.39}}
\expandafter\def\csname GW231029_111508_PYCBCCHIRPMASS\endcsname{\reviewed{\text{--}}}
\expandafter\def\csname GW231102_052214_PYCBCCHIRPMASS\endcsname{\reviewed{\text{--}}}
\expandafter\def\csname GW231102_071736_PYCBCCHIRPMASS\endcsname{\reviewed{7.91}}
\expandafter\def\csname GW231102_232433_PYCBCCHIRPMASS\endcsname{\reviewed{\text{--}}}
\expandafter\def\csname GW231104_133418_PYCBCCHIRPMASS\endcsname{\reviewed{11.33}}
\expandafter\def\csname GW231108_125142_PYCBCCHIRPMASS\endcsname{\reviewed{24.40}}
\expandafter\def\csname GW231110_040320_PYCBCCHIRPMASS\endcsname{\reviewed{18.33}}
\expandafter\def\csname GW231113_062050_PYCBCCHIRPMASS\endcsname{\reviewed{62.61}}
\expandafter\def\csname GW231113_112825_PYCBCCHIRPMASS\endcsname{\reviewed{\text{--}}}
\expandafter\def\csname GW231113_122623_PYCBCCHIRPMASS\endcsname{\reviewed{45.70}}
\expandafter\def\csname GW231113_150041_PYCBCCHIRPMASS\endcsname{\reviewed{62.61}}
\expandafter\def\csname GW231113_200417_PYCBCCHIRPMASS\endcsname{\reviewed{9.80}}
\expandafter\def\csname GW231114_043211_PYCBCCHIRPMASS\endcsname{\reviewed{14.82}}
\expandafter\def\csname GW231118_005626_PYCBCCHIRPMASS\endcsname{\reviewed{17.14}}
\expandafter\def\csname GW231118_071402_PYCBCCHIRPMASS\endcsname{\reviewed{51.16}}
\expandafter\def\csname GW231118_090602_PYCBCCHIRPMASS\endcsname{\reviewed{10.62}}
\expandafter\def\csname GW231119_075248_PYCBCCHIRPMASS\endcsname{\reviewed{62.61}}
\expandafter\def\csname GW231120_022103_PYCBCCHIRPMASS\endcsname{\reviewed{9.05}}
\expandafter\def\csname GW231123_135430_PYCBCCHIRPMASS\endcsname{\reviewed{124.79}}
\expandafter\def\csname GW231126_010928_PYCBCCHIRPMASS\endcsname{\reviewed{40.01}}
\expandafter\def\csname GW231127_061546_PYCBCCHIRPMASS\endcsname{\reviewed{45.67}}
\expandafter\def\csname GW231127_165300_PYCBCCHIRPMASS\endcsname{\reviewed{51.16}}
\expandafter\def\csname GW231129_081745_PYCBCCHIRPMASS\endcsname{\reviewed{51.16}}
\expandafter\def\csname GW231204_090648_PYCBCCHIRPMASS\endcsname{\reviewed{\text{--}}}
\expandafter\def\csname GW231206_010629_PYCBCCHIRPMASS\endcsname{\reviewed{47.24}}
\expandafter\def\csname GW231206_233134_PYCBCCHIRPMASS\endcsname{\reviewed{38.70}}
\expandafter\def\csname GW231206_233901_PYCBCCHIRPMASS\endcsname{\reviewed{38.70}}
\expandafter\def\csname GW231213_111417_PYCBCCHIRPMASS\endcsname{\reviewed{45.67}}
\expandafter\def\csname GW231220_173406_PYCBCCHIRPMASS\endcsname{\reviewed{62.61}}
\expandafter\def\csname GW231221_135041_PYCBCCHIRPMASS\endcsname{\reviewed{59.02}}
\expandafter\def\csname GW231223_032836_PYCBCCHIRPMASS\endcsname{\reviewed{62.61}}
\expandafter\def\csname GW231223_075055_PYCBCCHIRPMASS\endcsname{\reviewed{9.29}}
\expandafter\def\csname GW231223_202619_PYCBCCHIRPMASS\endcsname{\reviewed{10.13}}
\expandafter\def\csname GW231224_024321_PYCBCCHIRPMASS\endcsname{\reviewed{8.48}}
\expandafter\def\csname GW231226_101520_PYCBCCHIRPMASS\endcsname{\reviewed{32.47}}
\expandafter\def\csname GW231230_170116_PYCBCCHIRPMASS\endcsname{\reviewed{\text{--}}}
\expandafter\def\csname GW231231_120147_PYCBCCHIRPMASS\endcsname{\reviewed{51.16}}
\expandafter\def\csname GW231231_154016_PYCBCCHIRPMASS\endcsname{\reviewed{20.50}}
\expandafter\def\csname GW240104_164932_PYCBCCHIRPMASS\endcsname{\reviewed{34.52}}
\expandafter\def\csname GW240105_151143_PYCBCCHIRPMASS\endcsname{\reviewed{6.02}}
\expandafter\def\csname GW240107_013215_PYCBCCHIRPMASS\endcsname{\reviewed{51.16}}
\expandafter\def\csname GW240109_050431_PYCBCCHIRPMASS\endcsname{\reviewed{27.41}}

\expandafter\def\csname GW230517_044807_MINFAR\endcsname{\reviewed{\ensuremath{\ensuremath{8.5}~\mathrm{yr}^{-1}}}}
\expandafter\def\csname GW230518_125908_MINFAR\endcsname{\reviewed{\ensuremath{\ensuremath{1.0 \times 10^{-5}}~\mathrm{yr}^{-1}}}}
\expandafter\def\csname GW230528_145129_MINFAR\endcsname{\reviewed{\ensuremath{\ensuremath{14}~\mathrm{yr}^{-1}}}}
\expandafter\def\csname GW230529_181500_MINFAR\endcsname{\reviewed{\ensuremath{\ensuremath{2.2 \times 10^{-4}}~\mathrm{yr}^{-1}}}}
\expandafter\def\csname GW230531_141100_MINFAR\endcsname{\reviewed{\ensuremath{\ensuremath{3.5}~\mathrm{yr}^{-1}}}}
\expandafter\def\csname GW230601_224134_MINFAR\endcsname{\reviewed{\ensuremath{\ensuremath{1.0 \times 10^{-5}}~\mathrm{yr}^{-1}}}}
\expandafter\def\csname GW230603_174756_MINFAR\endcsname{\reviewed{\ensuremath{\ensuremath{4.0}~\mathrm{yr}^{-1}}}}
\expandafter\def\csname GW230605_065343_MINFAR\endcsname{\reviewed{\ensuremath{\ensuremath{1.0 \times 10^{-5}}~\mathrm{yr}^{-1}}}}
\expandafter\def\csname GW230606_004305_MINFAR\endcsname{\reviewed{\ensuremath{\ensuremath{4.1 \times 10^{-4}}~\mathrm{yr}^{-1}}}}
\expandafter\def\csname GW230606_024545_MINFAR\endcsname{\reviewed{\ensuremath{\ensuremath{1.5}~\mathrm{yr}^{-1}}}}
\expandafter\def\csname GW230606_065320_MINFAR\endcsname{\reviewed{\ensuremath{\ensuremath{7.9}~\mathrm{yr}^{-1}}}}
\expandafter\def\csname GW230608_205047_MINFAR\endcsname{\reviewed{\ensuremath{\ensuremath{0.0011}~\mathrm{yr}^{-1}}}}
\expandafter\def\csname GW230609_010824_MINFAR\endcsname{\reviewed{\ensuremath{\ensuremath{2.7}~\mathrm{yr}^{-1}}}}
\expandafter\def\csname GW230609_064958_MINFAR\endcsname{\reviewed{\ensuremath{\ensuremath{1.0 \times 10^{-4}}~\mathrm{yr}^{-1}}}}
\expandafter\def\csname GW230610_061439_MINFAR\endcsname{\reviewed{\ensuremath{\ensuremath{13}~\mathrm{yr}^{-1}}}}
\expandafter\def\csname GW230615_160825_MINFAR\endcsname{\reviewed{\ensuremath{\ensuremath{4.1}~\mathrm{yr}^{-1}}}}
\expandafter\def\csname GW230618_102550_MINFAR\endcsname{\reviewed{\ensuremath{\ensuremath{11}~\mathrm{yr}^{-1}}}}
\expandafter\def\csname GW230624_113103_MINFAR\endcsname{\reviewed{\ensuremath{\ensuremath{1.7 \times 10^{-4}}~\mathrm{yr}^{-1}}}}
\expandafter\def\csname GW230624_214944_MINFAR\endcsname{\reviewed{\ensuremath{\ensuremath{2.2}~\mathrm{yr}^{-1}}}}
\expandafter\def\csname GW230625_211655_MINFAR\endcsname{\reviewed{\ensuremath{\ensuremath{9.8}~\mathrm{yr}^{-1}}}}
\expandafter\def\csname GW230627_015337_MINFAR\endcsname{\reviewed{\ensuremath{\ensuremath{1.0 \times 10^{-5}}~\mathrm{yr}^{-1}}}}
\expandafter\def\csname GW230628_231200_MINFAR\endcsname{\reviewed{\ensuremath{\ensuremath{1.0 \times 10^{-5}}~\mathrm{yr}^{-1}}}}
\expandafter\def\csname GW230630_070659_MINFAR\endcsname{\reviewed{\ensuremath{\ensuremath{0.47}~\mathrm{yr}^{-1}}}}
\expandafter\def\csname GW230630_125806_MINFAR\endcsname{\reviewed{\ensuremath{\ensuremath{0.048}~\mathrm{yr}^{-1}}}}
\expandafter\def\csname GW230630_234532_MINFAR\endcsname{\reviewed{\ensuremath{\ensuremath{4.2 \times 10^{-4}}~\mathrm{yr}^{-1}}}}
\expandafter\def\csname GW230702_162025_MINFAR\endcsname{\reviewed{\ensuremath{\ensuremath{6.5}~\mathrm{yr}^{-1}}}}
\expandafter\def\csname GW230702_185453_MINFAR\endcsname{\reviewed{\ensuremath{\ensuremath{1.0 \times 10^{-5}}~\mathrm{yr}^{-1}}}}
\expandafter\def\csname GW230704_021211_MINFAR\endcsname{\reviewed{\ensuremath{\ensuremath{0.037}~\mathrm{yr}^{-1}}}}
\expandafter\def\csname GW230704_212616_MINFAR\endcsname{\reviewed{\ensuremath{\ensuremath{0.51}~\mathrm{yr}^{-1}}}}
\expandafter\def\csname GW230706_104333_MINFAR\endcsname{\reviewed{\ensuremath{\ensuremath{0.22}~\mathrm{yr}^{-1}}}}
\expandafter\def\csname GW230707_124047_MINFAR\endcsname{\reviewed{\ensuremath{\ensuremath{4.2 \times 10^{-4}}~\mathrm{yr}^{-1}}}}
\expandafter\def\csname GW230708_053705_MINFAR\endcsname{\reviewed{\ensuremath{\ensuremath{0.028}~\mathrm{yr}^{-1}}}}
\expandafter\def\csname GW230708_071859_MINFAR\endcsname{\reviewed{\ensuremath{\ensuremath{1.4}~\mathrm{yr}^{-1}}}}
\expandafter\def\csname GW230708_230935_MINFAR\endcsname{\reviewed{\ensuremath{\ensuremath{0.0010}~\mathrm{yr}^{-1}}}}
\expandafter\def\csname GW230709_063445_MINFAR\endcsname{\reviewed{\ensuremath{\ensuremath{3.3}~\mathrm{yr}^{-1}}}}
\expandafter\def\csname GW230709_122727_MINFAR\endcsname{\reviewed{\ensuremath{\ensuremath{9.7 \times 10^{-4}}~\mathrm{yr}^{-1}}}}
\expandafter\def\csname GW230712_090405_MINFAR\endcsname{\reviewed{\ensuremath{\ensuremath{0.018}~\mathrm{yr}^{-1}}}}
\expandafter\def\csname GW230717_102139_MINFAR\endcsname{\reviewed{\ensuremath{\ensuremath{6.8}~\mathrm{yr}^{-1}}}}
\expandafter\def\csname GW230721_222634_MINFAR\endcsname{\reviewed{\ensuremath{\ensuremath{4.1}~\mathrm{yr}^{-1}}}}
\expandafter\def\csname GW230723_084820_MINFAR\endcsname{\reviewed{\ensuremath{\ensuremath{3.9}~\mathrm{yr}^{-1}}}}
\expandafter\def\csname GW230723_101834_MINFAR\endcsname{\reviewed{\ensuremath{\ensuremath{2.2 \times 10^{-4}}~\mathrm{yr}^{-1}}}}
\expandafter\def\csname GW230726_002940_MINFAR\endcsname{\reviewed{\ensuremath{\ensuremath{1.0 \times 10^{-5}}~\mathrm{yr}^{-1}}}}
\expandafter\def\csname GW230728_083628_MINFAR\endcsname{\reviewed{\ensuremath{\ensuremath{1.4}~\mathrm{yr}^{-1}}}}
\expandafter\def\csname GW230729_082317_MINFAR\endcsname{\reviewed{\ensuremath{\ensuremath{0.17}~\mathrm{yr}^{-1}}}}
\expandafter\def\csname GW230731_215307_MINFAR\endcsname{\reviewed{\ensuremath{\ensuremath{1.0 \times 10^{-5}}~\mathrm{yr}^{-1}}}}
\expandafter\def\csname GW230803_033412_MINFAR\endcsname{\reviewed{\ensuremath{\ensuremath{0.044}~\mathrm{yr}^{-1}}}}
\expandafter\def\csname GW230805_034249_MINFAR\endcsname{\reviewed{\ensuremath{\ensuremath{2.9 \times 10^{-4}}~\mathrm{yr}^{-1}}}}
\expandafter\def\csname GW230806_204041_MINFAR\endcsname{\reviewed{\ensuremath{\ensuremath{0.0035}~\mathrm{yr}^{-1}}}}
\expandafter\def\csname GW230807_205045_MINFAR\endcsname{\reviewed{\ensuremath{\ensuremath{2.9}~\mathrm{yr}^{-1}}}}
\expandafter\def\csname GW230811_032116_MINFAR\endcsname{\reviewed{\ensuremath{\ensuremath{1.0 \times 10^{-5}}~\mathrm{yr}^{-1}}}}
\expandafter\def\csname GW230814_061920_MINFAR\endcsname{\reviewed{\ensuremath{\ensuremath{5.9 \times 10^{-4}}~\mathrm{yr}^{-1}}}}
\expandafter\def\csname GW230814_230901_MINFAR\endcsname{\reviewed{\ensuremath{\ensuremath{1.0 \times 10^{-5}}~\mathrm{yr}^{-1}}}}
\expandafter\def\csname GW230817_212349_MINFAR\endcsname{\reviewed{\ensuremath{\ensuremath{2.0}~\mathrm{yr}^{-1}}}}
\expandafter\def\csname GW230819_171910_MINFAR\endcsname{\reviewed{\ensuremath{\ensuremath{0.011}~\mathrm{yr}^{-1}}}}
\expandafter\def\csname GW230820_212515_MINFAR\endcsname{\reviewed{\ensuremath{\ensuremath{0.24}~\mathrm{yr}^{-1}}}}
\expandafter\def\csname GW230822_230337_MINFAR\endcsname{\reviewed{\ensuremath{\ensuremath{1.4}~\mathrm{yr}^{-1}}}}
\expandafter\def\csname GW230823_142524_MINFAR\endcsname{\reviewed{\ensuremath{\ensuremath{1.6}~\mathrm{yr}^{-1}}}}
\expandafter\def\csname GW230824_033047_MINFAR\endcsname{\reviewed{\ensuremath{\ensuremath{1.0 \times 10^{-5}}~\mathrm{yr}^{-1}}}}
\expandafter\def\csname GW230824_135331_MINFAR\endcsname{\reviewed{\ensuremath{\ensuremath{6.2}~\mathrm{yr}^{-1}}}}
\expandafter\def\csname GW230825_041334_MINFAR\endcsname{\reviewed{\ensuremath{\ensuremath{0.093}~\mathrm{yr}^{-1}}}}
\expandafter\def\csname GW230830_064744_MINFAR\endcsname{\reviewed{\ensuremath{\ensuremath{3.2}~\mathrm{yr}^{-1}}}}
\expandafter\def\csname GW230831_015414_MINFAR\endcsname{\reviewed{\ensuremath{\ensuremath{0.036}~\mathrm{yr}^{-1}}}}
\expandafter\def\csname GW230831_134621_MINFAR\endcsname{\reviewed{\ensuremath{\ensuremath{2.8}~\mathrm{yr}^{-1}}}}
\expandafter\def\csname GW230902_122814_MINFAR\endcsname{\reviewed{\ensuremath{\ensuremath{2.0}~\mathrm{yr}^{-1}}}}
\expandafter\def\csname GW230902_150325_MINFAR\endcsname{\reviewed{\ensuremath{\ensuremath{7.4}~\mathrm{yr}^{-1}}}}
\expandafter\def\csname GW230902_172430_MINFAR\endcsname{\reviewed{\ensuremath{\ensuremath{10}~\mathrm{yr}^{-1}}}}
\expandafter\def\csname GW230902_224555_MINFAR\endcsname{\reviewed{\ensuremath{\ensuremath{14}~\mathrm{yr}^{-1}}}}
\expandafter\def\csname GW230904_051013_MINFAR\endcsname{\reviewed{\ensuremath{\ensuremath{3.7 \times 10^{-5}}~\mathrm{yr}^{-1}}}}
\expandafter\def\csname GW230904_152545_MINFAR\endcsname{\reviewed{\ensuremath{\ensuremath{4.4}~\mathrm{yr}^{-1}}}}
\expandafter\def\csname GW230911_195324_MINFAR\endcsname{\reviewed{\ensuremath{\ensuremath{1.0 \times 10^{-3}}~\mathrm{yr}^{-1}}}}
\expandafter\def\csname GW230914_111401_MINFAR\endcsname{\reviewed{\ensuremath{\ensuremath{1.0 \times 10^{-5}}~\mathrm{yr}^{-1}}}}
\expandafter\def\csname GW230919_215712_MINFAR\endcsname{\reviewed{\ensuremath{\ensuremath{1.0 \times 10^{-5}}~\mathrm{yr}^{-1}}}}
\expandafter\def\csname GW230920_064709_MINFAR\endcsname{\reviewed{\ensuremath{\ensuremath{3.2}~\mathrm{yr}^{-1}}}}
\expandafter\def\csname GW230920_071124_MINFAR\endcsname{\reviewed{\ensuremath{\ensuremath{1.0 \times 10^{-5}}~\mathrm{yr}^{-1}}}}
\expandafter\def\csname GW230922_020344_MINFAR\endcsname{\reviewed{\ensuremath{\ensuremath{1.0 \times 10^{-5}}~\mathrm{yr}^{-1}}}}
\expandafter\def\csname GW230922_040658_MINFAR\endcsname{\reviewed{\ensuremath{\ensuremath{1.0 \times 10^{-5}}~\mathrm{yr}^{-1}}}}
\expandafter\def\csname GW230924_124453_MINFAR\endcsname{\reviewed{\ensuremath{\ensuremath{1.0 \times 10^{-5}}~\mathrm{yr}^{-1}}}}
\expandafter\def\csname GW230925_143957_MINFAR\endcsname{\reviewed{\ensuremath{\ensuremath{8.2}~\mathrm{yr}^{-1}}}}
\expandafter\def\csname GW230927_043729_MINFAR\endcsname{\reviewed{\ensuremath{\ensuremath{1.0 \times 10^{-5}}~\mathrm{yr}^{-1}}}}
\expandafter\def\csname GW230927_153832_MINFAR\endcsname{\reviewed{\ensuremath{\ensuremath{1.0 \times 10^{-5}}~\mathrm{yr}^{-1}}}}
\expandafter\def\csname GW230928_215827_MINFAR\endcsname{\reviewed{\ensuremath{\ensuremath{1.4 \times 10^{-5}}~\mathrm{yr}^{-1}}}}
\expandafter\def\csname GW230930_110730_MINFAR\endcsname{\reviewed{\ensuremath{\ensuremath{0.095}~\mathrm{yr}^{-1}}}}
\expandafter\def\csname GW231001_140220_MINFAR\endcsname{\reviewed{\ensuremath{\ensuremath{1.5 \times 10^{-5}}~\mathrm{yr}^{-1}}}}
\expandafter\def\csname GW231002_143916_MINFAR\endcsname{\reviewed{\ensuremath{\ensuremath{1.0}~\mathrm{yr}^{-1}}}}
\expandafter\def\csname GW231004_232346_MINFAR\endcsname{\reviewed{\ensuremath{\ensuremath{0.16}~\mathrm{yr}^{-1}}}}
\expandafter\def\csname GW231005_021030_MINFAR\endcsname{\reviewed{\ensuremath{\ensuremath{0.010}~\mathrm{yr}^{-1}}}}
\expandafter\def\csname GW231005_091549_MINFAR\endcsname{\reviewed{\ensuremath{\ensuremath{0.040}~\mathrm{yr}^{-1}}}}
\expandafter\def\csname GW231005_144455_MINFAR\endcsname{\reviewed{\ensuremath{\ensuremath{14}~\mathrm{yr}^{-1}}}}
\expandafter\def\csname GW231007_134720_MINFAR\endcsname{\reviewed{\ensuremath{\ensuremath{8.3}~\mathrm{yr}^{-1}}}}
\expandafter\def\csname GW231008_142521_MINFAR\endcsname{\reviewed{\ensuremath{\ensuremath{0.0015}~\mathrm{yr}^{-1}}}}
\expandafter\def\csname GW231013_135504_MINFAR\endcsname{\reviewed{\ensuremath{\ensuremath{15}~\mathrm{yr}^{-1}}}}
\expandafter\def\csname GW231014_040532_MINFAR\endcsname{\reviewed{\ensuremath{\ensuremath{0.21}~\mathrm{yr}^{-1}}}}
\expandafter\def\csname GW231018_233037_MINFAR\endcsname{\reviewed{\ensuremath{\ensuremath{0.68}~\mathrm{yr}^{-1}}}}
\expandafter\def\csname GW231020_142947_MINFAR\endcsname{\reviewed{\ensuremath{\ensuremath{1.0 \times 10^{-5}}~\mathrm{yr}^{-1}}}}
\expandafter\def\csname GW231024_023603_MINFAR\endcsname{\reviewed{\ensuremath{\ensuremath{14}~\mathrm{yr}^{-1}}}}
\expandafter\def\csname GW231025_142306_MINFAR\endcsname{\reviewed{\ensuremath{\ensuremath{5.3}~\mathrm{yr}^{-1}}}}
\expandafter\def\csname GW231026_130704_MINFAR\endcsname{\reviewed{\ensuremath{\ensuremath{0.76}~\mathrm{yr}^{-1}}}}
\expandafter\def\csname GW231028_153006_MINFAR\endcsname{\reviewed{\ensuremath{\ensuremath{1.0 \times 10^{-5}}~\mathrm{yr}^{-1}}}}
\expandafter\def\csname GW231029_111508_MINFAR\endcsname{\reviewed{\ensuremath{\ensuremath{5.1 \times 10^{-5}}~\mathrm{yr}^{-1}}}}
\expandafter\def\csname GW231102_052214_MINFAR\endcsname{\reviewed{\ensuremath{\ensuremath{4.0}~\mathrm{yr}^{-1}}}}
\expandafter\def\csname GW231102_071736_MINFAR\endcsname{\reviewed{\ensuremath{\ensuremath{1.0 \times 10^{-5}}~\mathrm{yr}^{-1}}}}
\expandafter\def\csname GW231102_232433_MINFAR\endcsname{\reviewed{\ensuremath{\ensuremath{2.5}~\mathrm{yr}^{-1}}}}
\expandafter\def\csname GW231104_133418_MINFAR\endcsname{\reviewed{\ensuremath{\ensuremath{1.0 \times 10^{-5}}~\mathrm{yr}^{-1}}}}
\expandafter\def\csname GW231108_125142_MINFAR\endcsname{\reviewed{\ensuremath{\ensuremath{1.0 \times 10^{-5}}~\mathrm{yr}^{-1}}}}
\expandafter\def\csname GW231110_040320_MINFAR\endcsname{\reviewed{\ensuremath{\ensuremath{1.0 \times 10^{-5}}~\mathrm{yr}^{-1}}}}
\expandafter\def\csname GW231113_062050_MINFAR\endcsname{\reviewed{\ensuremath{\ensuremath{5.4}~\mathrm{yr}^{-1}}}}
\expandafter\def\csname GW231113_112825_MINFAR\endcsname{\reviewed{\ensuremath{\ensuremath{14}~\mathrm{yr}^{-1}}}}
\expandafter\def\csname GW231113_122623_MINFAR\endcsname{\reviewed{\ensuremath{\ensuremath{0.063}~\mathrm{yr}^{-1}}}}
\expandafter\def\csname GW231113_150041_MINFAR\endcsname{\reviewed{\ensuremath{\ensuremath{0.50}~\mathrm{yr}^{-1}}}}
\expandafter\def\csname GW231113_200417_MINFAR\endcsname{\reviewed{\ensuremath{\ensuremath{2.7 \times 10^{-5}}~\mathrm{yr}^{-1}}}}
\expandafter\def\csname GW231114_043211_MINFAR\endcsname{\reviewed{\ensuremath{\ensuremath{1.2 \times 10^{-4}}~\mathrm{yr}^{-1}}}}
\expandafter\def\csname GW231118_005626_MINFAR\endcsname{\reviewed{\ensuremath{\ensuremath{1.0 \times 10^{-5}}~\mathrm{yr}^{-1}}}}
\expandafter\def\csname GW231118_071402_MINFAR\endcsname{\reviewed{\ensuremath{\ensuremath{2.2 \times 10^{-4}}~\mathrm{yr}^{-1}}}}
\expandafter\def\csname GW231118_090602_MINFAR\endcsname{\reviewed{\ensuremath{\ensuremath{1.0 \times 10^{-5}}~\mathrm{yr}^{-1}}}}
\expandafter\def\csname GW231119_075248_MINFAR\endcsname{\reviewed{\ensuremath{\ensuremath{0.0029}~\mathrm{yr}^{-1}}}}
\expandafter\def\csname GW231120_022103_MINFAR\endcsname{\reviewed{\ensuremath{\ensuremath{1.6}~\mathrm{yr}^{-1}}}}
\expandafter\def\csname GW231123_135430_MINFAR\endcsname{\reviewed{\ensuremath{\ensuremath{1.0 \times 10^{-5}}~\mathrm{yr}^{-1}}}}
\expandafter\def\csname GW231126_010928_MINFAR\endcsname{\reviewed{\ensuremath{\ensuremath{2.1}~\mathrm{yr}^{-1}}}}
\expandafter\def\csname GW231127_061546_MINFAR\endcsname{\reviewed{\ensuremath{\ensuremath{11}~\mathrm{yr}^{-1}}}}
\expandafter\def\csname GW231127_165300_MINFAR\endcsname{\reviewed{\ensuremath{\ensuremath{0.010}~\mathrm{yr}^{-1}}}}
\expandafter\def\csname GW231129_081745_MINFAR\endcsname{\reviewed{\ensuremath{\ensuremath{0.056}~\mathrm{yr}^{-1}}}}
\expandafter\def\csname GW231204_090648_MINFAR\endcsname{\reviewed{\ensuremath{\ensuremath{3.5}~\mathrm{yr}^{-1}}}}
\expandafter\def\csname GW231206_010629_MINFAR\endcsname{\reviewed{\ensuremath{\ensuremath{6.9}~\mathrm{yr}^{-1}}}}
\expandafter\def\csname GW231206_233134_MINFAR\endcsname{\reviewed{\ensuremath{\ensuremath{1.0 \times 10^{-5}}~\mathrm{yr}^{-1}}}}
\expandafter\def\csname GW231206_233901_MINFAR\endcsname{\reviewed{\ensuremath{\ensuremath{1.0 \times 10^{-5}}~\mathrm{yr}^{-1}}}}
\expandafter\def\csname GW231213_111417_MINFAR\endcsname{\reviewed{\ensuremath{\ensuremath{1.0 \times 10^{-5}}~\mathrm{yr}^{-1}}}}
\expandafter\def\csname GW231220_173406_MINFAR\endcsname{\reviewed{\ensuremath{\ensuremath{3.0}~\mathrm{yr}^{-1}}}}
\expandafter\def\csname GW231221_135041_MINFAR\endcsname{\reviewed{\ensuremath{\ensuremath{0.54}~\mathrm{yr}^{-1}}}}
\expandafter\def\csname GW231223_032836_MINFAR\endcsname{\reviewed{\ensuremath{\ensuremath{3.6 \times 10^{-4}}~\mathrm{yr}^{-1}}}}
\expandafter\def\csname GW231223_075055_MINFAR\endcsname{\reviewed{\ensuremath{\ensuremath{0.23}~\mathrm{yr}^{-1}}}}
\expandafter\def\csname GW231223_202619_MINFAR\endcsname{\reviewed{\ensuremath{\ensuremath{0.0020}~\mathrm{yr}^{-1}}}}
\expandafter\def\csname GW231224_024321_MINFAR\endcsname{\reviewed{\ensuremath{\ensuremath{1.0 \times 10^{-5}}~\mathrm{yr}^{-1}}}}
\expandafter\def\csname GW231226_101520_MINFAR\endcsname{\reviewed{\ensuremath{\ensuremath{1.0 \times 10^{-5}}~\mathrm{yr}^{-1}}}}
\expandafter\def\csname GW231230_170116_MINFAR\endcsname{\reviewed{\ensuremath{\ensuremath{0.42}~\mathrm{yr}^{-1}}}}
\expandafter\def\csname GW231231_120147_MINFAR\endcsname{\reviewed{\ensuremath{\ensuremath{2.0}~\mathrm{yr}^{-1}}}}
\expandafter\def\csname GW231231_154016_MINFAR\endcsname{\reviewed{\ensuremath{\ensuremath{1.0 \times 10^{-5}}~\mathrm{yr}^{-1}}}}
\expandafter\def\csname GW240104_164932_MINFAR\endcsname{\reviewed{\ensuremath{\ensuremath{1.0 \times 10^{-5}}~\mathrm{yr}^{-1}}}}
\expandafter\def\csname GW240105_151143_MINFAR\endcsname{\reviewed{\ensuremath{\ensuremath{3.3}~\mathrm{yr}^{-1}}}}
\expandafter\def\csname GW240107_013215_MINFAR\endcsname{\reviewed{\ensuremath{\ensuremath{0.0094}~\mathrm{yr}^{-1}}}}
\expandafter\def\csname GW240109_050431_MINFAR\endcsname{\reviewed{\ensuremath{\ensuremath{2.2 \times 10^{-4}}~\mathrm{yr}^{-1}}}}

\expandafter\def\csname GW230517_044807_CWBFAR\endcsname{\reviewed{\text{--}}}
\expandafter\def\csname GW230518_125908_CWBFAR\endcsname{\reviewed{\text{--}}}
\expandafter\def\csname GW230528_145129_CWBFAR\endcsname{\reviewed{\text{--}}}
\expandafter\def\csname GW230529_181500_CWBFAR\endcsname{\reviewed{\text{--}}}
\expandafter\def\csname GW230531_141100_CWBFAR\endcsname{\reviewed{\text{--}}}
\expandafter\def\csname GW230601_224134_CWBFAR\endcsname{\reviewed{\ensuremath{0.0013}}}
\expandafter\def\csname GW230603_174756_CWBFAR\endcsname{\reviewed{\text{--}}}
\expandafter\def\csname GW230605_065343_CWBFAR\endcsname{\reviewed{\ensuremath{560}}}
\expandafter\def\csname GW230606_004305_CWBFAR\endcsname{\reviewed{\ensuremath{0.0067}}}
\expandafter\def\csname GW230606_024545_CWBFAR\endcsname{\reviewed{\text{--}}}
\expandafter\def\csname GW230606_065320_CWBFAR\endcsname{\reviewed{\text{--}}}
\expandafter\def\csname GW230608_205047_CWBFAR\endcsname{\reviewed{\ensuremath{0.032}}}
\expandafter\def\csname GW230609_010824_CWBFAR\endcsname{\reviewed{\ensuremath{46}}}
\expandafter\def\csname GW230609_064958_CWBFAR\endcsname{\reviewed{\ensuremath{0.0013}}}
\expandafter\def\csname GW230610_061439_CWBFAR\endcsname{\reviewed{\text{--}}}
\expandafter\def\csname GW230615_160825_CWBFAR\endcsname{\reviewed{\ensuremath{320}}}
\expandafter\def\csname GW230618_102550_CWBFAR\endcsname{\reviewed{\text{--}}}
\expandafter\def\csname GW230624_113103_CWBFAR\endcsname{\reviewed{\ensuremath{0.0022}}}
\expandafter\def\csname GW230624_214944_CWBFAR\endcsname{\reviewed{\text{--}}}
\expandafter\def\csname GW230625_211655_CWBFAR\endcsname{\reviewed{\text{--}}}
\expandafter\def\csname GW230627_015337_CWBFAR\endcsname{\reviewed{\ensuremath{0.0011}}}
\expandafter\def\csname GW230628_231200_CWBFAR\endcsname{\reviewed{\ensuremath{0.0011}}}
\expandafter\def\csname GW230630_070659_CWBFAR\endcsname{\reviewed{\text{--}}}
\expandafter\def\csname GW230630_125806_CWBFAR\endcsname{\reviewed{\ensuremath{0.16}}}
\expandafter\def\csname GW230630_234532_CWBFAR\endcsname{\reviewed{\text{--}}}
\expandafter\def\csname GW230702_162025_CWBFAR\endcsname{\reviewed{\text{--}}}
\expandafter\def\csname GW230702_185453_CWBFAR\endcsname{\reviewed{\ensuremath{0.0089}}}
\expandafter\def\csname GW230704_021211_CWBFAR\endcsname{\reviewed{\text{--}}}
\expandafter\def\csname GW230704_212616_CWBFAR\endcsname{\reviewed{\ensuremath{43}}}
\expandafter\def\csname GW230706_104333_CWBFAR\endcsname{\reviewed{\text{--}}}
\expandafter\def\csname GW230707_124047_CWBFAR\endcsname{\reviewed{\ensuremath{0.0011}}}
\expandafter\def\csname GW230708_053705_CWBFAR\endcsname{\reviewed{\text{--}}}
\expandafter\def\csname GW230708_071859_CWBFAR\endcsname{\reviewed{\ensuremath{5.3}}}
\expandafter\def\csname GW230708_230935_CWBFAR\endcsname{\reviewed{\ensuremath{1.2}}}
\expandafter\def\csname GW230709_063445_CWBFAR\endcsname{\reviewed{\ensuremath{310}}}
\expandafter\def\csname GW230709_122727_CWBFAR\endcsname{\reviewed{\ensuremath{0.071}}}
\expandafter\def\csname GW230712_090405_CWBFAR\endcsname{\reviewed{\ensuremath{0.018}}}
\expandafter\def\csname GW230717_102139_CWBFAR\endcsname{\reviewed{\text{--}}}
\expandafter\def\csname GW230721_222634_CWBFAR\endcsname{\reviewed{\ensuremath{290}}}
\expandafter\def\csname GW230723_084820_CWBFAR\endcsname{\reviewed{\ensuremath{3.9}}}
\expandafter\def\csname GW230723_101834_CWBFAR\endcsname{\reviewed{\text{--}}}
\expandafter\def\csname GW230726_002940_CWBFAR\endcsname{\reviewed{\text{--}}}
\expandafter\def\csname GW230728_083628_CWBFAR\endcsname{\reviewed{\text{--}}}
\expandafter\def\csname GW230729_082317_CWBFAR\endcsname{\reviewed{\text{--}}}
\expandafter\def\csname GW230731_215307_CWBFAR\endcsname{\reviewed{\text{--}}}
\expandafter\def\csname GW230803_033412_CWBFAR\endcsname{\reviewed{\ensuremath{3.0}}}
\expandafter\def\csname GW230805_034249_CWBFAR\endcsname{\reviewed{\ensuremath{7.5}}}
\expandafter\def\csname GW230806_204041_CWBFAR\endcsname{\reviewed{\ensuremath{0.0065}}}
\expandafter\def\csname GW230807_205045_CWBFAR\endcsname{\reviewed{\ensuremath{30}}}
\expandafter\def\csname GW230811_032116_CWBFAR\endcsname{\reviewed{\ensuremath{0.0013}}}
\expandafter\def\csname GW230814_061920_CWBFAR\endcsname{\reviewed{\ensuremath{0.0039}}}
\expandafter\def\csname GW230814_230901_CWBFAR\endcsname{\reviewed{\text{--}}}
\expandafter\def\csname GW230817_212349_CWBFAR\endcsname{\reviewed{\text{--}}}
\expandafter\def\csname GW230819_171910_CWBFAR\endcsname{\reviewed{\ensuremath{0.011}}}
\expandafter\def\csname GW230820_212515_CWBFAR\endcsname{\reviewed{\ensuremath{68}}}
\expandafter\def\csname GW230822_230337_CWBFAR\endcsname{\reviewed{\ensuremath{95}}}
\expandafter\def\csname GW230823_142524_CWBFAR\endcsname{\reviewed{\text{--}}}
\expandafter\def\csname GW230824_033047_CWBFAR\endcsname{\reviewed{\ensuremath{0.0035}}}
\expandafter\def\csname GW230824_135331_CWBFAR\endcsname{\reviewed{\ensuremath{6.2}}}
\expandafter\def\csname GW230825_041334_CWBFAR\endcsname{\reviewed{\ensuremath{1.3}}}
\expandafter\def\csname GW230830_064744_CWBFAR\endcsname{\reviewed{\text{--}}}
\expandafter\def\csname GW230831_015414_CWBFAR\endcsname{\reviewed{\ensuremath{27}}}
\expandafter\def\csname GW230831_134621_CWBFAR\endcsname{\reviewed{\text{--}}}
\expandafter\def\csname GW230902_122814_CWBFAR\endcsname{\reviewed{\ensuremath{220}}}
\expandafter\def\csname GW230902_150325_CWBFAR\endcsname{\reviewed{\text{--}}}
\expandafter\def\csname GW230902_172430_CWBFAR\endcsname{\reviewed{\text{--}}}
\expandafter\def\csname GW230902_224555_CWBFAR\endcsname{\reviewed{\text{--}}}
\expandafter\def\csname GW230904_051013_CWBFAR\endcsname{\reviewed{\text{--}}}
\expandafter\def\csname GW230904_152545_CWBFAR\endcsname{\reviewed{\text{--}}}
\expandafter\def\csname GW230911_195324_CWBFAR\endcsname{\reviewed{\text{--}}}
\expandafter\def\csname GW230914_111401_CWBFAR\endcsname{\reviewed{\ensuremath{0.0012}}}
\expandafter\def\csname GW230919_215712_CWBFAR\endcsname{\reviewed{\ensuremath{0.0012}}}
\expandafter\def\csname GW230920_064709_CWBFAR\endcsname{\reviewed{\text{--}}}
\expandafter\def\csname GW230920_071124_CWBFAR\endcsname{\reviewed{\ensuremath{0.0012}}}
\expandafter\def\csname GW230922_020344_CWBFAR\endcsname{\reviewed{\ensuremath{0.013}}}
\expandafter\def\csname GW230922_040658_CWBFAR\endcsname{\reviewed{\ensuremath{0.0012}}}
\expandafter\def\csname GW230924_124453_CWBFAR\endcsname{\reviewed{\ensuremath{0.0012}}}
\expandafter\def\csname GW230925_143957_CWBFAR\endcsname{\reviewed{\ensuremath{35}}}
\expandafter\def\csname GW230927_043729_CWBFAR\endcsname{\reviewed{\ensuremath{0.0012}}}
\expandafter\def\csname GW230927_153832_CWBFAR\endcsname{\reviewed{\ensuremath{0.0012}}}
\expandafter\def\csname GW230928_215827_CWBFAR\endcsname{\reviewed{\ensuremath{0.0035}}}
\expandafter\def\csname GW230930_110730_CWBFAR\endcsname{\reviewed{\ensuremath{5.4}}}
\expandafter\def\csname GW231001_140220_CWBFAR\endcsname{\reviewed{\ensuremath{0.0012}}}
\expandafter\def\csname GW231002_143916_CWBFAR\endcsname{\reviewed{\text{--}}}
\expandafter\def\csname GW231004_232346_CWBFAR\endcsname{\reviewed{\ensuremath{0.16}}}
\expandafter\def\csname GW231005_021030_CWBFAR\endcsname{\reviewed{\ensuremath{0.010}}}
\expandafter\def\csname GW231005_091549_CWBFAR\endcsname{\reviewed{\ensuremath{54}}}
\expandafter\def\csname GW231005_144455_CWBFAR\endcsname{\reviewed{\text{--}}}
\expandafter\def\csname GW231007_134720_CWBFAR\endcsname{\reviewed{\text{--}}}
\expandafter\def\csname GW231008_142521_CWBFAR\endcsname{\reviewed{\text{--}}}
\expandafter\def\csname GW231013_135504_CWBFAR\endcsname{\reviewed{\text{--}}}
\expandafter\def\csname GW231014_040532_CWBFAR\endcsname{\reviewed{\ensuremath{29}}}
\expandafter\def\csname GW231018_233037_CWBFAR\endcsname{\reviewed{\text{--}}}
\expandafter\def\csname GW231020_142947_CWBFAR\endcsname{\reviewed{\text{--}}}
\expandafter\def\csname GW231024_023603_CWBFAR\endcsname{\reviewed{\text{--}}}
\expandafter\def\csname GW231025_142306_CWBFAR\endcsname{\reviewed{\ensuremath{370}}}
\expandafter\def\csname GW231026_130704_CWBFAR\endcsname{\reviewed{\text{--}}}
\expandafter\def\csname GW231028_153006_CWBFAR\endcsname{\reviewed{\ensuremath{0.0012}}}
\expandafter\def\csname GW231029_111508_CWBFAR\endcsname{\reviewed{\text{--}}}
\expandafter\def\csname GW231102_052214_CWBFAR\endcsname{\reviewed{\ensuremath{75}}}
\expandafter\def\csname GW231102_071736_CWBFAR\endcsname{\reviewed{\ensuremath{0.0012}}}
\expandafter\def\csname GW231102_232433_CWBFAR\endcsname{\reviewed{\text{--}}}
\expandafter\def\csname GW231104_133418_CWBFAR\endcsname{\reviewed{\text{--}}}
\expandafter\def\csname GW231108_125142_CWBFAR\endcsname{\reviewed{\ensuremath{2.1 \times 10^{-4}}}}
\expandafter\def\csname GW231110_040320_CWBFAR\endcsname{\reviewed{\text{--}}}
\expandafter\def\csname GW231113_062050_CWBFAR\endcsname{\reviewed{\text{--}}}
\expandafter\def\csname GW231113_112825_CWBFAR\endcsname{\reviewed{\text{--}}}
\expandafter\def\csname GW231113_122623_CWBFAR\endcsname{\reviewed{\text{--}}}
\expandafter\def\csname GW231113_150041_CWBFAR\endcsname{\reviewed{\ensuremath{2.4}}}
\expandafter\def\csname GW231113_200417_CWBFAR\endcsname{\reviewed{\text{--}}}
\expandafter\def\csname GW231114_043211_CWBFAR\endcsname{\reviewed{\text{--}}}
\expandafter\def\csname GW231118_005626_CWBFAR\endcsname{\reviewed{\text{--}}}
\expandafter\def\csname GW231118_071402_CWBFAR\endcsname{\reviewed{\ensuremath{0.078}}}
\expandafter\def\csname GW231118_090602_CWBFAR\endcsname{\reviewed{\text{--}}}
\expandafter\def\csname GW231119_075248_CWBFAR\endcsname{\reviewed{\ensuremath{22}}}
\expandafter\def\csname GW231120_022103_CWBFAR\endcsname{\reviewed{\text{--}}}
\expandafter\def\csname GW231123_135430_CWBFAR\endcsname{\reviewed{\ensuremath{1.0 \times 10^{-4}}}}
\expandafter\def\csname GW231126_010928_CWBFAR\endcsname{\reviewed{\ensuremath{4.6}}}
\expandafter\def\csname GW231127_061546_CWBFAR\endcsname{\reviewed{\text{--}}}
\expandafter\def\csname GW231127_165300_CWBFAR\endcsname{\reviewed{\ensuremath{0.010}}}
\expandafter\def\csname GW231129_081745_CWBFAR\endcsname{\reviewed{\ensuremath{0.056}}}
\expandafter\def\csname GW231204_090648_CWBFAR\endcsname{\reviewed{\text{--}}}
\expandafter\def\csname GW231206_010629_CWBFAR\endcsname{\reviewed{\ensuremath{17}}}
\expandafter\def\csname GW231206_233134_CWBFAR\endcsname{\reviewed{\ensuremath{0.0012}}}
\expandafter\def\csname GW231206_233901_CWBFAR\endcsname{\reviewed{\ensuremath{0.0012}}}
\expandafter\def\csname GW231213_111417_CWBFAR\endcsname{\reviewed{\ensuremath{0.0046}}}
\expandafter\def\csname GW231220_173406_CWBFAR\endcsname{\reviewed{\ensuremath{68}}}
\expandafter\def\csname GW231221_135041_CWBFAR\endcsname{\reviewed{\ensuremath{0.54}}}
\expandafter\def\csname GW231223_032836_CWBFAR\endcsname{\reviewed{\ensuremath{0.0046}}}
\expandafter\def\csname GW231223_075055_CWBFAR\endcsname{\reviewed{\text{--}}}
\expandafter\def\csname GW231223_202619_CWBFAR\endcsname{\reviewed{\text{--}}}
\expandafter\def\csname GW231224_024321_CWBFAR\endcsname{\reviewed{\text{--}}}
\expandafter\def\csname GW231226_101520_CWBFAR\endcsname{\reviewed{\ensuremath{0.0012}}}
\expandafter\def\csname GW231230_170116_CWBFAR\endcsname{\reviewed{\ensuremath{0.42}}}
\expandafter\def\csname GW231231_120147_CWBFAR\endcsname{\reviewed{\ensuremath{7.5}}}
\expandafter\def\csname GW231231_154016_CWBFAR\endcsname{\reviewed{\text{--}}}
\expandafter\def\csname GW240104_164932_CWBFAR\endcsname{\reviewed{\text{--}}}
\expandafter\def\csname GW240105_151143_CWBFAR\endcsname{\reviewed{\text{--}}}
\expandafter\def\csname GW240107_013215_CWBFAR\endcsname{\reviewed{\ensuremath{0.37}}}
\expandafter\def\csname GW240109_050431_CWBFAR\endcsname{\reviewed{\text{--}}}

\expandafter\def\csname GW230517_044807_CWBIFAR\endcsname{\reviewed{\text{--}}}
\expandafter\def\csname GW230518_125908_CWBIFAR\endcsname{\reviewed{\text{--}}}
\expandafter\def\csname GW230528_145129_CWBIFAR\endcsname{\reviewed{\text{--}}}
\expandafter\def\csname GW230529_181500_CWBIFAR\endcsname{\reviewed{\text{--}}}
\expandafter\def\csname GW230531_141100_CWBIFAR\endcsname{\reviewed{\text{--}}}
\expandafter\def\csname GW230601_224134_CWBIFAR\endcsname{\reviewed{\ensuremath{750}}}
\expandafter\def\csname GW230603_174756_CWBIFAR\endcsname{\reviewed{\text{--}}}
\expandafter\def\csname GW230605_065343_CWBIFAR\endcsname{\reviewed{\ensuremath{0.0018}}}
\expandafter\def\csname GW230606_004305_CWBIFAR\endcsname{\reviewed{\ensuremath{150}}}
\expandafter\def\csname GW230606_024545_CWBIFAR\endcsname{\reviewed{\text{--}}}
\expandafter\def\csname GW230606_065320_CWBIFAR\endcsname{\reviewed{\text{--}}}
\expandafter\def\csname GW230608_205047_CWBIFAR\endcsname{\reviewed{\ensuremath{31}}}
\expandafter\def\csname GW230609_010824_CWBIFAR\endcsname{\reviewed{\ensuremath{0.022}}}
\expandafter\def\csname GW230609_064958_CWBIFAR\endcsname{\reviewed{\ensuremath{750}}}
\expandafter\def\csname GW230610_061439_CWBIFAR\endcsname{\reviewed{\text{--}}}
\expandafter\def\csname GW230615_160825_CWBIFAR\endcsname{\reviewed{\ensuremath{0.0031}}}
\expandafter\def\csname GW230618_102550_CWBIFAR\endcsname{\reviewed{\text{--}}}
\expandafter\def\csname GW230624_113103_CWBIFAR\endcsname{\reviewed{\ensuremath{450}}}
\expandafter\def\csname GW230624_214944_CWBIFAR\endcsname{\reviewed{\text{--}}}
\expandafter\def\csname GW230625_211655_CWBIFAR\endcsname{\reviewed{\text{--}}}
\expandafter\def\csname GW230627_015337_CWBIFAR\endcsname{\reviewed{\ensuremath{900}}}
\expandafter\def\csname GW230628_231200_CWBIFAR\endcsname{\reviewed{\ensuremath{900}}}
\expandafter\def\csname GW230630_070659_CWBIFAR\endcsname{\reviewed{\text{--}}}
\expandafter\def\csname GW230630_125806_CWBIFAR\endcsname{\reviewed{\ensuremath{6.1}}}
\expandafter\def\csname GW230630_234532_CWBIFAR\endcsname{\reviewed{\text{--}}}
\expandafter\def\csname GW230702_162025_CWBIFAR\endcsname{\reviewed{\text{--}}}
\expandafter\def\csname GW230702_185453_CWBIFAR\endcsname{\reviewed{\ensuremath{110}}}
\expandafter\def\csname GW230704_021211_CWBIFAR\endcsname{\reviewed{\text{--}}}
\expandafter\def\csname GW230704_212616_CWBIFAR\endcsname{\reviewed{\ensuremath{0.023}}}
\expandafter\def\csname GW230706_104333_CWBIFAR\endcsname{\reviewed{\text{--}}}
\expandafter\def\csname GW230707_124047_CWBIFAR\endcsname{\reviewed{\ensuremath{900}}}
\expandafter\def\csname GW230708_053705_CWBIFAR\endcsname{\reviewed{\text{--}}}
\expandafter\def\csname GW230708_071859_CWBIFAR\endcsname{\reviewed{\ensuremath{0.19}}}
\expandafter\def\csname GW230708_230935_CWBIFAR\endcsname{\reviewed{\ensuremath{0.81}}}
\expandafter\def\csname GW230709_063445_CWBIFAR\endcsname{\reviewed{\ensuremath{0.0032}}}
\expandafter\def\csname GW230709_122727_CWBIFAR\endcsname{\reviewed{\ensuremath{14}}}
\expandafter\def\csname GW230712_090405_CWBIFAR\endcsname{\reviewed{\ensuremath{56}}}
\expandafter\def\csname GW230717_102139_CWBIFAR\endcsname{\reviewed{\text{--}}}
\expandafter\def\csname GW230721_222634_CWBIFAR\endcsname{\reviewed{\ensuremath{0.0034}}}
\expandafter\def\csname GW230723_084820_CWBIFAR\endcsname{\reviewed{\ensuremath{0.26}}}
\expandafter\def\csname GW230723_101834_CWBIFAR\endcsname{\reviewed{\text{--}}}
\expandafter\def\csname GW230726_002940_CWBIFAR\endcsname{\reviewed{\text{--}}}
\expandafter\def\csname GW230728_083628_CWBIFAR\endcsname{\reviewed{\text{--}}}
\expandafter\def\csname GW230729_082317_CWBIFAR\endcsname{\reviewed{\text{--}}}
\expandafter\def\csname GW230731_215307_CWBIFAR\endcsname{\reviewed{\text{--}}}
\expandafter\def\csname GW230803_033412_CWBIFAR\endcsname{\reviewed{\ensuremath{0.33}}}
\expandafter\def\csname GW230805_034249_CWBIFAR\endcsname{\reviewed{\ensuremath{0.13}}}
\expandafter\def\csname GW230806_204041_CWBIFAR\endcsname{\reviewed{\ensuremath{150}}}
\expandafter\def\csname GW230807_205045_CWBIFAR\endcsname{\reviewed{\ensuremath{0.034}}}
\expandafter\def\csname GW230811_032116_CWBIFAR\endcsname{\reviewed{\ensuremath{770}}}
\expandafter\def\csname GW230814_061920_CWBIFAR\endcsname{\reviewed{\ensuremath{260}}}
\expandafter\def\csname GW230814_230901_CWBIFAR\endcsname{\reviewed{\text{--}}}
\expandafter\def\csname GW230817_212349_CWBIFAR\endcsname{\reviewed{\text{--}}}
\expandafter\def\csname GW230819_171910_CWBIFAR\endcsname{\reviewed{\ensuremath{95}}}
\expandafter\def\csname GW230820_212515_CWBIFAR\endcsname{\reviewed{\ensuremath{0.015}}}
\expandafter\def\csname GW230822_230337_CWBIFAR\endcsname{\reviewed{\ensuremath{0.010}}}
\expandafter\def\csname GW230823_142524_CWBIFAR\endcsname{\reviewed{\text{--}}}
\expandafter\def\csname GW230824_033047_CWBIFAR\endcsname{\reviewed{\ensuremath{280}}}
\expandafter\def\csname GW230824_135331_CWBIFAR\endcsname{\reviewed{\ensuremath{0.16}}}
\expandafter\def\csname GW230825_041334_CWBIFAR\endcsname{\reviewed{\ensuremath{0.78}}}
\expandafter\def\csname GW230830_064744_CWBIFAR\endcsname{\reviewed{\text{--}}}
\expandafter\def\csname GW230831_015414_CWBIFAR\endcsname{\reviewed{\ensuremath{0.038}}}
\expandafter\def\csname GW230831_134621_CWBIFAR\endcsname{\reviewed{\text{--}}}
\expandafter\def\csname GW230902_122814_CWBIFAR\endcsname{\reviewed{\ensuremath{0.0045}}}
\expandafter\def\csname GW230902_150325_CWBIFAR\endcsname{\reviewed{\text{--}}}
\expandafter\def\csname GW230902_172430_CWBIFAR\endcsname{\reviewed{\text{--}}}
\expandafter\def\csname GW230902_224555_CWBIFAR\endcsname{\reviewed{\text{--}}}
\expandafter\def\csname GW230904_051013_CWBIFAR\endcsname{\reviewed{\text{--}}}
\expandafter\def\csname GW230904_152545_CWBIFAR\endcsname{\reviewed{\text{--}}}
\expandafter\def\csname GW230911_195324_CWBIFAR\endcsname{\reviewed{\text{--}}}
\expandafter\def\csname GW230914_111401_CWBIFAR\endcsname{\reviewed{\ensuremath{860}}}
\expandafter\def\csname GW230919_215712_CWBIFAR\endcsname{\reviewed{\ensuremath{860}}}
\expandafter\def\csname GW230920_064709_CWBIFAR\endcsname{\reviewed{\text{--}}}
\expandafter\def\csname GW230920_071124_CWBIFAR\endcsname{\reviewed{\ensuremath{860}}}
\expandafter\def\csname GW230922_020344_CWBIFAR\endcsname{\reviewed{\ensuremath{78}}}
\expandafter\def\csname GW230922_040658_CWBIFAR\endcsname{\reviewed{\ensuremath{860}}}
\expandafter\def\csname GW230924_124453_CWBIFAR\endcsname{\reviewed{\ensuremath{860}}}
\expandafter\def\csname GW230925_143957_CWBIFAR\endcsname{\reviewed{\ensuremath{0.029}}}
\expandafter\def\csname GW230927_043729_CWBIFAR\endcsname{\reviewed{\ensuremath{860}}}
\expandafter\def\csname GW230927_153832_CWBIFAR\endcsname{\reviewed{\ensuremath{860}}}
\expandafter\def\csname GW230928_215827_CWBIFAR\endcsname{\reviewed{\ensuremath{290}}}
\expandafter\def\csname GW230930_110730_CWBIFAR\endcsname{\reviewed{\ensuremath{0.19}}}
\expandafter\def\csname GW231001_140220_CWBIFAR\endcsname{\reviewed{\ensuremath{860}}}
\expandafter\def\csname GW231002_143916_CWBIFAR\endcsname{\reviewed{\text{--}}}
\expandafter\def\csname GW231004_232346_CWBIFAR\endcsname{\reviewed{\ensuremath{6.1}}}
\expandafter\def\csname GW231005_021030_CWBIFAR\endcsname{\reviewed{\ensuremath{96}}}
\expandafter\def\csname GW231005_091549_CWBIFAR\endcsname{\reviewed{\ensuremath{0.018}}}
\expandafter\def\csname GW231005_144455_CWBIFAR\endcsname{\reviewed{\text{--}}}
\expandafter\def\csname GW231007_134720_CWBIFAR\endcsname{\reviewed{\text{--}}}
\expandafter\def\csname GW231008_142521_CWBIFAR\endcsname{\reviewed{\text{--}}}
\expandafter\def\csname GW231013_135504_CWBIFAR\endcsname{\reviewed{\text{--}}}
\expandafter\def\csname GW231014_040532_CWBIFAR\endcsname{\reviewed{\ensuremath{0.035}}}
\expandafter\def\csname GW231018_233037_CWBIFAR\endcsname{\reviewed{\text{--}}}
\expandafter\def\csname GW231020_142947_CWBIFAR\endcsname{\reviewed{\text{--}}}
\expandafter\def\csname GW231024_023603_CWBIFAR\endcsname{\reviewed{\text{--}}}
\expandafter\def\csname GW231025_142306_CWBIFAR\endcsname{\reviewed{\ensuremath{0.0027}}}
\expandafter\def\csname GW231026_130704_CWBIFAR\endcsname{\reviewed{\text{--}}}
\expandafter\def\csname GW231028_153006_CWBIFAR\endcsname{\reviewed{\ensuremath{820}}}
\expandafter\def\csname GW231029_111508_CWBIFAR\endcsname{\reviewed{\text{--}}}
\expandafter\def\csname GW231102_052214_CWBIFAR\endcsname{\reviewed{\ensuremath{0.013}}}
\expandafter\def\csname GW231102_071736_CWBIFAR\endcsname{\reviewed{\ensuremath{820}}}
\expandafter\def\csname GW231102_232433_CWBIFAR\endcsname{\reviewed{\text{--}}}
\expandafter\def\csname GW231104_133418_CWBIFAR\endcsname{\reviewed{\text{--}}}
\expandafter\def\csname GW231108_125142_CWBIFAR\endcsname{\reviewed{\ensuremath{4.8 \times 10^{3}}}}
\expandafter\def\csname GW231110_040320_CWBIFAR\endcsname{\reviewed{\text{--}}}
\expandafter\def\csname GW231113_062050_CWBIFAR\endcsname{\reviewed{\text{--}}}
\expandafter\def\csname GW231113_112825_CWBIFAR\endcsname{\reviewed{\text{--}}}
\expandafter\def\csname GW231113_122623_CWBIFAR\endcsname{\reviewed{\text{--}}}
\expandafter\def\csname GW231113_150041_CWBIFAR\endcsname{\reviewed{\ensuremath{0.42}}}
\expandafter\def\csname GW231113_200417_CWBIFAR\endcsname{\reviewed{\text{--}}}
\expandafter\def\csname GW231114_043211_CWBIFAR\endcsname{\reviewed{\text{--}}}
\expandafter\def\csname GW231118_005626_CWBIFAR\endcsname{\reviewed{\text{--}}}
\expandafter\def\csname GW231118_071402_CWBIFAR\endcsname{\reviewed{\ensuremath{13}}}
\expandafter\def\csname GW231118_090602_CWBIFAR\endcsname{\reviewed{\text{--}}}
\expandafter\def\csname GW231119_075248_CWBIFAR\endcsname{\reviewed{\ensuremath{0.046}}}
\expandafter\def\csname GW231120_022103_CWBIFAR\endcsname{\reviewed{\text{--}}}
\expandafter\def\csname GW231123_135430_CWBIFAR\endcsname{\reviewed{\ensuremath{9.7 \times 10^{3}}}}
\expandafter\def\csname GW231126_010928_CWBIFAR\endcsname{\reviewed{\ensuremath{0.22}}}
\expandafter\def\csname GW231127_061546_CWBIFAR\endcsname{\reviewed{\text{--}}}
\expandafter\def\csname GW231127_165300_CWBIFAR\endcsname{\reviewed{\ensuremath{97}}}
\expandafter\def\csname GW231129_081745_CWBIFAR\endcsname{\reviewed{\ensuremath{18}}}
\expandafter\def\csname GW231204_090648_CWBIFAR\endcsname{\reviewed{\text{--}}}
\expandafter\def\csname GW231206_010629_CWBIFAR\endcsname{\reviewed{\ensuremath{0.058}}}
\expandafter\def\csname GW231206_233134_CWBIFAR\endcsname{\reviewed{\ensuremath{860}}}
\expandafter\def\csname GW231206_233901_CWBIFAR\endcsname{\reviewed{\ensuremath{860}}}
\expandafter\def\csname GW231213_111417_CWBIFAR\endcsname{\reviewed{\ensuremath{220}}}
\expandafter\def\csname GW231220_173406_CWBIFAR\endcsname{\reviewed{\ensuremath{0.015}}}
\expandafter\def\csname GW231221_135041_CWBIFAR\endcsname{\reviewed{\ensuremath{1.9}}}
\expandafter\def\csname GW231223_032836_CWBIFAR\endcsname{\reviewed{\ensuremath{220}}}
\expandafter\def\csname GW231223_075055_CWBIFAR\endcsname{\reviewed{\text{--}}}
\expandafter\def\csname GW231223_202619_CWBIFAR\endcsname{\reviewed{\text{--}}}
\expandafter\def\csname GW231224_024321_CWBIFAR\endcsname{\reviewed{\text{--}}}
\expandafter\def\csname GW231226_101520_CWBIFAR\endcsname{\reviewed{\ensuremath{860}}}
\expandafter\def\csname GW231230_170116_CWBIFAR\endcsname{\reviewed{\ensuremath{2.4}}}
\expandafter\def\csname GW231231_120147_CWBIFAR\endcsname{\reviewed{\ensuremath{0.13}}}
\expandafter\def\csname GW231231_154016_CWBIFAR\endcsname{\reviewed{\text{--}}}
\expandafter\def\csname GW240104_164932_CWBIFAR\endcsname{\reviewed{\text{--}}}
\expandafter\def\csname GW240105_151143_CWBIFAR\endcsname{\reviewed{\text{--}}}
\expandafter\def\csname GW240107_013215_CWBIFAR\endcsname{\reviewed{\ensuremath{2.7}}}
\expandafter\def\csname GW240109_050431_CWBIFAR\endcsname{\reviewed{\text{--}}}

\expandafter\def\csname GW230517_044807_CWBSNR\endcsname{\reviewed{\text{--}}}
\expandafter\def\csname GW230518_125908_CWBSNR\endcsname{\reviewed{\text{--}}}
\expandafter\def\csname GW230528_145129_CWBSNR\endcsname{\reviewed{\text{--}}}
\expandafter\def\csname GW230529_181500_CWBSNR\endcsname{\reviewed{\text{--}}}
\expandafter\def\csname GW230531_141100_CWBSNR\endcsname{\reviewed{\text{--}}}
\expandafter\def\csname GW230601_224134_CWBSNR\endcsname{\reviewed{\ensuremath{13.4}}}
\expandafter\def\csname GW230603_174756_CWBSNR\endcsname{\reviewed{\text{--}}}
\expandafter\def\csname GW230605_065343_CWBSNR\endcsname{\reviewed{\ensuremath{7.5}}}
\expandafter\def\csname GW230606_004305_CWBSNR\endcsname{\reviewed{\ensuremath{11.1}}}
\expandafter\def\csname GW230606_024545_CWBSNR\endcsname{\reviewed{\text{--}}}
\expandafter\def\csname GW230606_065320_CWBSNR\endcsname{\reviewed{\text{--}}}
\expandafter\def\csname GW230608_205047_CWBSNR\endcsname{\reviewed{\ensuremath{9.9}}}
\expandafter\def\csname GW230609_010824_CWBSNR\endcsname{\reviewed{\ensuremath{8.0}}}
\expandafter\def\csname GW230609_064958_CWBSNR\endcsname{\reviewed{\ensuremath{10.6}}}
\expandafter\def\csname GW230610_061439_CWBSNR\endcsname{\reviewed{\text{--}}}
\expandafter\def\csname GW230615_160825_CWBSNR\endcsname{\reviewed{\ensuremath{8.9}}}
\expandafter\def\csname GW230618_102550_CWBSNR\endcsname{\reviewed{\text{--}}}
\expandafter\def\csname GW230624_113103_CWBSNR\endcsname{\reviewed{\ensuremath{11.4}}}
\expandafter\def\csname GW230624_214944_CWBSNR\endcsname{\reviewed{\text{--}}}
\expandafter\def\csname GW230625_211655_CWBSNR\endcsname{\reviewed{\text{--}}}
\expandafter\def\csname GW230627_015337_CWBSNR\endcsname{\reviewed{\ensuremath{27.8}}}
\expandafter\def\csname GW230628_231200_CWBSNR\endcsname{\reviewed{\ensuremath{16.4}}}
\expandafter\def\csname GW230630_070659_CWBSNR\endcsname{\reviewed{\text{--}}}
\expandafter\def\csname GW230630_125806_CWBSNR\endcsname{\reviewed{\ensuremath{9.0}}}
\expandafter\def\csname GW230630_234532_CWBSNR\endcsname{\reviewed{\text{--}}}
\expandafter\def\csname GW230702_162025_CWBSNR\endcsname{\reviewed{\text{--}}}
\expandafter\def\csname GW230702_185453_CWBSNR\endcsname{\reviewed{\ensuremath{10.1}}}
\expandafter\def\csname GW230704_021211_CWBSNR\endcsname{\reviewed{\text{--}}}
\expandafter\def\csname GW230704_212616_CWBSNR\endcsname{\reviewed{\ensuremath{8.3}}}
\expandafter\def\csname GW230706_104333_CWBSNR\endcsname{\reviewed{\text{--}}}
\expandafter\def\csname GW230707_124047_CWBSNR\endcsname{\reviewed{\ensuremath{11.9}}}
\expandafter\def\csname GW230708_053705_CWBSNR\endcsname{\reviewed{\text{--}}}
\expandafter\def\csname GW230708_071859_CWBSNR\endcsname{\reviewed{\ensuremath{9.1}}}
\expandafter\def\csname GW230708_230935_CWBSNR\endcsname{\reviewed{\ensuremath{10.0}}}
\expandafter\def\csname GW230709_063445_CWBSNR\endcsname{\reviewed{\ensuremath{7.9}}}
\expandafter\def\csname GW230709_122727_CWBSNR\endcsname{\reviewed{\ensuremath{10.2}}}
\expandafter\def\csname GW230712_090405_CWBSNR\endcsname{\reviewed{\ensuremath{9.5}}}
\expandafter\def\csname GW230717_102139_CWBSNR\endcsname{\reviewed{\text{--}}}
\expandafter\def\csname GW230721_222634_CWBSNR\endcsname{\reviewed{\ensuremath{7.9}}}
\expandafter\def\csname GW230723_084820_CWBSNR\endcsname{\reviewed{\ensuremath{8.4}}}
\expandafter\def\csname GW230723_101834_CWBSNR\endcsname{\reviewed{\text{--}}}
\expandafter\def\csname GW230726_002940_CWBSNR\endcsname{\reviewed{\text{--}}}
\expandafter\def\csname GW230728_083628_CWBSNR\endcsname{\reviewed{\text{--}}}
\expandafter\def\csname GW230729_082317_CWBSNR\endcsname{\reviewed{\text{--}}}
\expandafter\def\csname GW230731_215307_CWBSNR\endcsname{\reviewed{\text{--}}}
\expandafter\def\csname GW230803_033412_CWBSNR\endcsname{\reviewed{\ensuremath{9.4}}}
\expandafter\def\csname GW230805_034249_CWBSNR\endcsname{\reviewed{\ensuremath{9.5}}}
\expandafter\def\csname GW230806_204041_CWBSNR\endcsname{\reviewed{\ensuremath{9.4}}}
\expandafter\def\csname GW230807_205045_CWBSNR\endcsname{\reviewed{\ensuremath{7.9}}}
\expandafter\def\csname GW230811_032116_CWBSNR\endcsname{\reviewed{\ensuremath{13.6}}}
\expandafter\def\csname GW230814_061920_CWBSNR\endcsname{\reviewed{\ensuremath{11.2}}}
\expandafter\def\csname GW230814_230901_CWBSNR\endcsname{\reviewed{\text{--}}}
\expandafter\def\csname GW230817_212349_CWBSNR\endcsname{\reviewed{\text{--}}}
\expandafter\def\csname GW230819_171910_CWBSNR\endcsname{\reviewed{\ensuremath{9.9}}}
\expandafter\def\csname GW230820_212515_CWBSNR\endcsname{\reviewed{\ensuremath{7.9}}}
\expandafter\def\csname GW230822_230337_CWBSNR\endcsname{\reviewed{\ensuremath{8.3}}}
\expandafter\def\csname GW230823_142524_CWBSNR\endcsname{\reviewed{\text{--}}}
\expandafter\def\csname GW230824_033047_CWBSNR\endcsname{\reviewed{\ensuremath{11.1}}}
\expandafter\def\csname GW230824_135331_CWBSNR\endcsname{\reviewed{\ensuremath{9.7}}}
\expandafter\def\csname GW230825_041334_CWBSNR\endcsname{\reviewed{\ensuremath{8.8}}}
\expandafter\def\csname GW230830_064744_CWBSNR\endcsname{\reviewed{\text{--}}}
\expandafter\def\csname GW230831_015414_CWBSNR\endcsname{\reviewed{\ensuremath{7.8}}}
\expandafter\def\csname GW230831_134621_CWBSNR\endcsname{\reviewed{\text{--}}}
\expandafter\def\csname GW230902_122814_CWBSNR\endcsname{\reviewed{\ensuremath{8.1}}}
\expandafter\def\csname GW230902_150325_CWBSNR\endcsname{\reviewed{\text{--}}}
\expandafter\def\csname GW230902_172430_CWBSNR\endcsname{\reviewed{\text{--}}}
\expandafter\def\csname GW230902_224555_CWBSNR\endcsname{\reviewed{\text{--}}}
\expandafter\def\csname GW230904_051013_CWBSNR\endcsname{\reviewed{\text{--}}}
\expandafter\def\csname GW230904_152545_CWBSNR\endcsname{\reviewed{\text{--}}}
\expandafter\def\csname GW230911_195324_CWBSNR\endcsname{\reviewed{\text{--}}}
\expandafter\def\csname GW230914_111401_CWBSNR\endcsname{\reviewed{\ensuremath{17.2}}}
\expandafter\def\csname GW230919_215712_CWBSNR\endcsname{\reviewed{\ensuremath{16.8}}}
\expandafter\def\csname GW230920_064709_CWBSNR\endcsname{\reviewed{\text{--}}}
\expandafter\def\csname GW230920_071124_CWBSNR\endcsname{\reviewed{\ensuremath{11.1}}}
\expandafter\def\csname GW230922_020344_CWBSNR\endcsname{\reviewed{\ensuremath{13.4}}}
\expandafter\def\csname GW230922_040658_CWBSNR\endcsname{\reviewed{\ensuremath{12.5}}}
\expandafter\def\csname GW230924_124453_CWBSNR\endcsname{\reviewed{\ensuremath{13.5}}}
\expandafter\def\csname GW230925_143957_CWBSNR\endcsname{\reviewed{\ensuremath{8.0}}}
\expandafter\def\csname GW230927_043729_CWBSNR\endcsname{\reviewed{\ensuremath{12.1}}}
\expandafter\def\csname GW230927_153832_CWBSNR\endcsname{\reviewed{\ensuremath{20.3}}}
\expandafter\def\csname GW230928_215827_CWBSNR\endcsname{\reviewed{\ensuremath{10.5}}}
\expandafter\def\csname GW230930_110730_CWBSNR\endcsname{\reviewed{\ensuremath{9.0}}}
\expandafter\def\csname GW231001_140220_CWBSNR\endcsname{\reviewed{\ensuremath{11.5}}}
\expandafter\def\csname GW231002_143916_CWBSNR\endcsname{\reviewed{\text{--}}}
\expandafter\def\csname GW231004_232346_CWBSNR\endcsname{\reviewed{\ensuremath{8.9}}}
\expandafter\def\csname GW231005_021030_CWBSNR\endcsname{\reviewed{\ensuremath{10.4}}}
\expandafter\def\csname GW231005_091549_CWBSNR\endcsname{\reviewed{\ensuremath{11.0}}}
\expandafter\def\csname GW231005_144455_CWBSNR\endcsname{\reviewed{\text{--}}}
\expandafter\def\csname GW231007_134720_CWBSNR\endcsname{\reviewed{\text{--}}}
\expandafter\def\csname GW231008_142521_CWBSNR\endcsname{\reviewed{\text{--}}}
\expandafter\def\csname GW231013_135504_CWBSNR\endcsname{\reviewed{\text{--}}}
\expandafter\def\csname GW231014_040532_CWBSNR\endcsname{\reviewed{\ensuremath{8.6}}}
\expandafter\def\csname GW231018_233037_CWBSNR\endcsname{\reviewed{\text{--}}}
\expandafter\def\csname GW231020_142947_CWBSNR\endcsname{\reviewed{\text{--}}}
\expandafter\def\csname GW231024_023603_CWBSNR\endcsname{\reviewed{\text{--}}}
\expandafter\def\csname GW231025_142306_CWBSNR\endcsname{\reviewed{\ensuremath{8.0}}}
\expandafter\def\csname GW231026_130704_CWBSNR\endcsname{\reviewed{\text{--}}}
\expandafter\def\csname GW231028_153006_CWBSNR\endcsname{\reviewed{\ensuremath{22.4}}}
\expandafter\def\csname GW231029_111508_CWBSNR\endcsname{\reviewed{\text{--}}}
\expandafter\def\csname GW231102_052214_CWBSNR\endcsname{\reviewed{\ensuremath{7.7}}}
\expandafter\def\csname GW231102_071736_CWBSNR\endcsname{\reviewed{\ensuremath{15.6}}}
\expandafter\def\csname GW231102_232433_CWBSNR\endcsname{\reviewed{\text{--}}}
\expandafter\def\csname GW231104_133418_CWBSNR\endcsname{\reviewed{\text{--}}}
\expandafter\def\csname GW231108_125142_CWBSNR\endcsname{\reviewed{\ensuremath{12.6}}}
\expandafter\def\csname GW231110_040320_CWBSNR\endcsname{\reviewed{\text{--}}}
\expandafter\def\csname GW231113_062050_CWBSNR\endcsname{\reviewed{\text{--}}}
\expandafter\def\csname GW231113_112825_CWBSNR\endcsname{\reviewed{\text{--}}}
\expandafter\def\csname GW231113_122623_CWBSNR\endcsname{\reviewed{\text{--}}}
\expandafter\def\csname GW231113_150041_CWBSNR\endcsname{\reviewed{\ensuremath{8.7}}}
\expandafter\def\csname GW231113_200417_CWBSNR\endcsname{\reviewed{\text{--}}}
\expandafter\def\csname GW231114_043211_CWBSNR\endcsname{\reviewed{\text{--}}}
\expandafter\def\csname GW231118_005626_CWBSNR\endcsname{\reviewed{\text{--}}}
\expandafter\def\csname GW231118_071402_CWBSNR\endcsname{\reviewed{\ensuremath{9.2}}}
\expandafter\def\csname GW231118_090602_CWBSNR\endcsname{\reviewed{\text{--}}}
\expandafter\def\csname GW231119_075248_CWBSNR\endcsname{\reviewed{\ensuremath{7.9}}}
\expandafter\def\csname GW231120_022103_CWBSNR\endcsname{\reviewed{\text{--}}}
\expandafter\def\csname GW231123_135430_CWBSNR\endcsname{\reviewed{\ensuremath{21.8}}}
\expandafter\def\csname GW231126_010928_CWBSNR\endcsname{\reviewed{\ensuremath{9.1}}}
\expandafter\def\csname GW231127_061546_CWBSNR\endcsname{\reviewed{\text{--}}}
\expandafter\def\csname GW231127_165300_CWBSNR\endcsname{\reviewed{\ensuremath{9.9}}}
\expandafter\def\csname GW231129_081745_CWBSNR\endcsname{\reviewed{\ensuremath{9.4}}}
\expandafter\def\csname GW231204_090648_CWBSNR\endcsname{\reviewed{\text{--}}}
\expandafter\def\csname GW231206_010629_CWBSNR\endcsname{\reviewed{\ensuremath{9.7}}}
\expandafter\def\csname GW231206_233134_CWBSNR\endcsname{\reviewed{\ensuremath{12.8}}}
\expandafter\def\csname GW231206_233901_CWBSNR\endcsname{\reviewed{\ensuremath{21.9}}}
\expandafter\def\csname GW231213_111417_CWBSNR\endcsname{\reviewed{\ensuremath{10.0}}}
\expandafter\def\csname GW231220_173406_CWBSNR\endcsname{\reviewed{\ensuremath{7.9}}}
\expandafter\def\csname GW231221_135041_CWBSNR\endcsname{\reviewed{\ensuremath{10.0}}}
\expandafter\def\csname GW231223_032836_CWBSNR\endcsname{\reviewed{\ensuremath{10.2}}}
\expandafter\def\csname GW231223_075055_CWBSNR\endcsname{\reviewed{\text{--}}}
\expandafter\def\csname GW231223_202619_CWBSNR\endcsname{\reviewed{\text{--}}}
\expandafter\def\csname GW231224_024321_CWBSNR\endcsname{\reviewed{\text{--}}}
\expandafter\def\csname GW231226_101520_CWBSNR\endcsname{\reviewed{\ensuremath{34.7}}}
\expandafter\def\csname GW231230_170116_CWBSNR\endcsname{\reviewed{\ensuremath{8.2}}}
\expandafter\def\csname GW231231_120147_CWBSNR\endcsname{\reviewed{\ensuremath{11.3}}}
\expandafter\def\csname GW231231_154016_CWBSNR\endcsname{\reviewed{\text{--}}}
\expandafter\def\csname GW240104_164932_CWBSNR\endcsname{\reviewed{\text{--}}}
\expandafter\def\csname GW240105_151143_CWBSNR\endcsname{\reviewed{\text{--}}}
\expandafter\def\csname GW240107_013215_CWBSNR\endcsname{\reviewed{\ensuremath{9.4}}}
\expandafter\def\csname GW240109_050431_CWBSNR\endcsname{\reviewed{\text{--}}}

\expandafter\def\csname GW230517_044807_CWBLIVINGSTONSNR\endcsname{\reviewed{\text{--}}}
\expandafter\def\csname GW230518_125908_CWBLIVINGSTONSNR\endcsname{\reviewed{\text{--}}}
\expandafter\def\csname GW230528_145129_CWBLIVINGSTONSNR\endcsname{\reviewed{\text{--}}}
\expandafter\def\csname GW230529_181500_CWBLIVINGSTONSNR\endcsname{\reviewed{\text{--}}}
\expandafter\def\csname GW230531_141100_CWBLIVINGSTONSNR\endcsname{\reviewed{\text{--}}}
\expandafter\def\csname GW230601_224134_CWBLIVINGSTONSNR\endcsname{\reviewed{\ensuremath{9.6}}}
\expandafter\def\csname GW230603_174756_CWBLIVINGSTONSNR\endcsname{\reviewed{\text{--}}}
\expandafter\def\csname GW230605_065343_CWBLIVINGSTONSNR\endcsname{\reviewed{\ensuremath{6.1}}}
\expandafter\def\csname GW230606_004305_CWBLIVINGSTONSNR\endcsname{\reviewed{\ensuremath{6.3}}}
\expandafter\def\csname GW230606_024545_CWBLIVINGSTONSNR\endcsname{\reviewed{\text{--}}}
\expandafter\def\csname GW230606_065320_CWBLIVINGSTONSNR\endcsname{\reviewed{\text{--}}}
\expandafter\def\csname GW230608_205047_CWBLIVINGSTONSNR\endcsname{\reviewed{\ensuremath{5.8}}}
\expandafter\def\csname GW230609_010824_CWBLIVINGSTONSNR\endcsname{\reviewed{\ensuremath{5.3}}}
\expandafter\def\csname GW230609_064958_CWBLIVINGSTONSNR\endcsname{\reviewed{\ensuremath{8.1}}}
\expandafter\def\csname GW230610_061439_CWBLIVINGSTONSNR\endcsname{\reviewed{\text{--}}}
\expandafter\def\csname GW230615_160825_CWBLIVINGSTONSNR\endcsname{\reviewed{\ensuremath{6.7}}}
\expandafter\def\csname GW230618_102550_CWBLIVINGSTONSNR\endcsname{\reviewed{\text{--}}}
\expandafter\def\csname GW230624_113103_CWBLIVINGSTONSNR\endcsname{\reviewed{\ensuremath{7.6}}}
\expandafter\def\csname GW230624_214944_CWBLIVINGSTONSNR\endcsname{\reviewed{\text{--}}}
\expandafter\def\csname GW230625_211655_CWBLIVINGSTONSNR\endcsname{\reviewed{\text{--}}}
\expandafter\def\csname GW230627_015337_CWBLIVINGSTONSNR\endcsname{\reviewed{\ensuremath{17.7}}}
\expandafter\def\csname GW230628_231200_CWBLIVINGSTONSNR\endcsname{\reviewed{\ensuremath{10.8}}}
\expandafter\def\csname GW230630_070659_CWBLIVINGSTONSNR\endcsname{\reviewed{\text{--}}}
\expandafter\def\csname GW230630_125806_CWBLIVINGSTONSNR\endcsname{\reviewed{\ensuremath{6.7}}}
\expandafter\def\csname GW230630_234532_CWBLIVINGSTONSNR\endcsname{\reviewed{\text{--}}}
\expandafter\def\csname GW230702_162025_CWBLIVINGSTONSNR\endcsname{\reviewed{\text{--}}}
\expandafter\def\csname GW230702_185453_CWBLIVINGSTONSNR\endcsname{\reviewed{\ensuremath{7.3}}}
\expandafter\def\csname GW230704_021211_CWBLIVINGSTONSNR\endcsname{\reviewed{\text{--}}}
\expandafter\def\csname GW230704_212616_CWBLIVINGSTONSNR\endcsname{\reviewed{\ensuremath{6.2}}}
\expandafter\def\csname GW230706_104333_CWBLIVINGSTONSNR\endcsname{\reviewed{\text{--}}}
\expandafter\def\csname GW230707_124047_CWBLIVINGSTONSNR\endcsname{\reviewed{\ensuremath{8.4}}}
\expandafter\def\csname GW230708_053705_CWBLIVINGSTONSNR\endcsname{\reviewed{\text{--}}}
\expandafter\def\csname GW230708_071859_CWBLIVINGSTONSNR\endcsname{\reviewed{\ensuremath{6.2}}}
\expandafter\def\csname GW230708_230935_CWBLIVINGSTONSNR\endcsname{\reviewed{\ensuremath{5.9}}}
\expandafter\def\csname GW230709_063445_CWBLIVINGSTONSNR\endcsname{\reviewed{\ensuremath{5.8}}}
\expandafter\def\csname GW230709_122727_CWBLIVINGSTONSNR\endcsname{\reviewed{\ensuremath{7.2}}}
\expandafter\def\csname GW230712_090405_CWBLIVINGSTONSNR\endcsname{\reviewed{\ensuremath{7.5}}}
\expandafter\def\csname GW230717_102139_CWBLIVINGSTONSNR\endcsname{\reviewed{\text{--}}}
\expandafter\def\csname GW230721_222634_CWBLIVINGSTONSNR\endcsname{\reviewed{\ensuremath{5.7}}}
\expandafter\def\csname GW230723_084820_CWBLIVINGSTONSNR\endcsname{\reviewed{\ensuremath{6.5}}}
\expandafter\def\csname GW230723_101834_CWBLIVINGSTONSNR\endcsname{\reviewed{\text{--}}}
\expandafter\def\csname GW230726_002940_CWBLIVINGSTONSNR\endcsname{\reviewed{\text{--}}}
\expandafter\def\csname GW230728_083628_CWBLIVINGSTONSNR\endcsname{\reviewed{\text{--}}}
\expandafter\def\csname GW230729_082317_CWBLIVINGSTONSNR\endcsname{\reviewed{\text{--}}}
\expandafter\def\csname GW230731_215307_CWBLIVINGSTONSNR\endcsname{\reviewed{\text{--}}}
\expandafter\def\csname GW230803_033412_CWBLIVINGSTONSNR\endcsname{\reviewed{\ensuremath{6.0}}}
\expandafter\def\csname GW230805_034249_CWBLIVINGSTONSNR\endcsname{\reviewed{\ensuremath{7.2}}}
\expandafter\def\csname GW230806_204041_CWBLIVINGSTONSNR\endcsname{\reviewed{\ensuremath{6.3}}}
\expandafter\def\csname GW230807_205045_CWBLIVINGSTONSNR\endcsname{\reviewed{\ensuremath{4.6}}}
\expandafter\def\csname GW230811_032116_CWBLIVINGSTONSNR\endcsname{\reviewed{\ensuremath{10.2}}}
\expandafter\def\csname GW230814_061920_CWBLIVINGSTONSNR\endcsname{\reviewed{\ensuremath{7.0}}}
\expandafter\def\csname GW230814_230901_CWBLIVINGSTONSNR\endcsname{\reviewed{\text{--}}}
\expandafter\def\csname GW230817_212349_CWBLIVINGSTONSNR\endcsname{\reviewed{\text{--}}}
\expandafter\def\csname GW230819_171910_CWBLIVINGSTONSNR\endcsname{\reviewed{\ensuremath{6.7}}}
\expandafter\def\csname GW230820_212515_CWBLIVINGSTONSNR\endcsname{\reviewed{\ensuremath{5.2}}}
\expandafter\def\csname GW230822_230337_CWBLIVINGSTONSNR\endcsname{\reviewed{\ensuremath{6.9}}}
\expandafter\def\csname GW230823_142524_CWBLIVINGSTONSNR\endcsname{\reviewed{\text{--}}}
\expandafter\def\csname GW230824_033047_CWBLIVINGSTONSNR\endcsname{\reviewed{\ensuremath{7.8}}}
\expandafter\def\csname GW230824_135331_CWBLIVINGSTONSNR\endcsname{\reviewed{\ensuremath{7.8}}}
\expandafter\def\csname GW230825_041334_CWBLIVINGSTONSNR\endcsname{\reviewed{\ensuremath{6.2}}}
\expandafter\def\csname GW230830_064744_CWBLIVINGSTONSNR\endcsname{\reviewed{\text{--}}}
\expandafter\def\csname GW230831_015414_CWBLIVINGSTONSNR\endcsname{\reviewed{\ensuremath{5.4}}}
\expandafter\def\csname GW230831_134621_CWBLIVINGSTONSNR\endcsname{\reviewed{\text{--}}}
\expandafter\def\csname GW230902_122814_CWBLIVINGSTONSNR\endcsname{\reviewed{\ensuremath{5.5}}}
\expandafter\def\csname GW230902_150325_CWBLIVINGSTONSNR\endcsname{\reviewed{\text{--}}}
\expandafter\def\csname GW230902_172430_CWBLIVINGSTONSNR\endcsname{\reviewed{\text{--}}}
\expandafter\def\csname GW230902_224555_CWBLIVINGSTONSNR\endcsname{\reviewed{\text{--}}}
\expandafter\def\csname GW230904_051013_CWBLIVINGSTONSNR\endcsname{\reviewed{\text{--}}}
\expandafter\def\csname GW230904_152545_CWBLIVINGSTONSNR\endcsname{\reviewed{\text{--}}}
\expandafter\def\csname GW230911_195324_CWBLIVINGSTONSNR\endcsname{\reviewed{\text{--}}}
\expandafter\def\csname GW230914_111401_CWBLIVINGSTONSNR\endcsname{\reviewed{\ensuremath{13.4}}}
\expandafter\def\csname GW230919_215712_CWBLIVINGSTONSNR\endcsname{\reviewed{\ensuremath{11.2}}}
\expandafter\def\csname GW230920_064709_CWBLIVINGSTONSNR\endcsname{\reviewed{\text{--}}}
\expandafter\def\csname GW230920_071124_CWBLIVINGSTONSNR\endcsname{\reviewed{\ensuremath{7.7}}}
\expandafter\def\csname GW230922_020344_CWBLIVINGSTONSNR\endcsname{\reviewed{\ensuremath{9.9}}}
\expandafter\def\csname GW230922_040658_CWBLIVINGSTONSNR\endcsname{\reviewed{\ensuremath{8.8}}}
\expandafter\def\csname GW230924_124453_CWBLIVINGSTONSNR\endcsname{\reviewed{\ensuremath{10.3}}}
\expandafter\def\csname GW230925_143957_CWBLIVINGSTONSNR\endcsname{\reviewed{\ensuremath{5.5}}}
\expandafter\def\csname GW230927_043729_CWBLIVINGSTONSNR\endcsname{\reviewed{\ensuremath{7.9}}}
\expandafter\def\csname GW230927_153832_CWBLIVINGSTONSNR\endcsname{\reviewed{\ensuremath{15.1}}}
\expandafter\def\csname GW230928_215827_CWBLIVINGSTONSNR\endcsname{\reviewed{\ensuremath{7.1}}}
\expandafter\def\csname GW230930_110730_CWBLIVINGSTONSNR\endcsname{\reviewed{\ensuremath{6.2}}}
\expandafter\def\csname GW231001_140220_CWBLIVINGSTONSNR\endcsname{\reviewed{\ensuremath{7.6}}}
\expandafter\def\csname GW231002_143916_CWBLIVINGSTONSNR\endcsname{\reviewed{\text{--}}}
\expandafter\def\csname GW231004_232346_CWBLIVINGSTONSNR\endcsname{\reviewed{\ensuremath{7.3}}}
\expandafter\def\csname GW231005_021030_CWBLIVINGSTONSNR\endcsname{\reviewed{\ensuremath{7.6}}}
\expandafter\def\csname GW231005_091549_CWBLIVINGSTONSNR\endcsname{\reviewed{\ensuremath{7.4}}}
\expandafter\def\csname GW231005_144455_CWBLIVINGSTONSNR\endcsname{\reviewed{\text{--}}}
\expandafter\def\csname GW231007_134720_CWBLIVINGSTONSNR\endcsname{\reviewed{\text{--}}}
\expandafter\def\csname GW231008_142521_CWBLIVINGSTONSNR\endcsname{\reviewed{\text{--}}}
\expandafter\def\csname GW231013_135504_CWBLIVINGSTONSNR\endcsname{\reviewed{\text{--}}}
\expandafter\def\csname GW231014_040532_CWBLIVINGSTONSNR\endcsname{\reviewed{\ensuremath{6.6}}}
\expandafter\def\csname GW231018_233037_CWBLIVINGSTONSNR\endcsname{\reviewed{\text{--}}}
\expandafter\def\csname GW231020_142947_CWBLIVINGSTONSNR\endcsname{\reviewed{\text{--}}}
\expandafter\def\csname GW231024_023603_CWBLIVINGSTONSNR\endcsname{\reviewed{\text{--}}}
\expandafter\def\csname GW231025_142306_CWBLIVINGSTONSNR\endcsname{\reviewed{\ensuremath{6.5}}}
\expandafter\def\csname GW231026_130704_CWBLIVINGSTONSNR\endcsname{\reviewed{\text{--}}}
\expandafter\def\csname GW231028_153006_CWBLIVINGSTONSNR\endcsname{\reviewed{\ensuremath{17.4}}}
\expandafter\def\csname GW231029_111508_CWBLIVINGSTONSNR\endcsname{\reviewed{\text{--}}}
\expandafter\def\csname GW231102_052214_CWBLIVINGSTONSNR\endcsname{\reviewed{\ensuremath{4.6}}}
\expandafter\def\csname GW231102_071736_CWBLIVINGSTONSNR\endcsname{\reviewed{\ensuremath{11.1}}}
\expandafter\def\csname GW231102_232433_CWBLIVINGSTONSNR\endcsname{\reviewed{\text{--}}}
\expandafter\def\csname GW231104_133418_CWBLIVINGSTONSNR\endcsname{\reviewed{\text{--}}}
\expandafter\def\csname GW231108_125142_CWBLIVINGSTONSNR\endcsname{\reviewed{\ensuremath{9.7}}}
\expandafter\def\csname GW231110_040320_CWBLIVINGSTONSNR\endcsname{\reviewed{\text{--}}}
\expandafter\def\csname GW231113_062050_CWBLIVINGSTONSNR\endcsname{\reviewed{\text{--}}}
\expandafter\def\csname GW231113_112825_CWBLIVINGSTONSNR\endcsname{\reviewed{\text{--}}}
\expandafter\def\csname GW231113_122623_CWBLIVINGSTONSNR\endcsname{\reviewed{\text{--}}}
\expandafter\def\csname GW231113_150041_CWBLIVINGSTONSNR\endcsname{\reviewed{\ensuremath{5.7}}}
\expandafter\def\csname GW231113_200417_CWBLIVINGSTONSNR\endcsname{\reviewed{\text{--}}}
\expandafter\def\csname GW231114_043211_CWBLIVINGSTONSNR\endcsname{\reviewed{\text{--}}}
\expandafter\def\csname GW231118_005626_CWBLIVINGSTONSNR\endcsname{\reviewed{\text{--}}}
\expandafter\def\csname GW231118_071402_CWBLIVINGSTONSNR\endcsname{\reviewed{\ensuremath{7.0}}}
\expandafter\def\csname GW231118_090602_CWBLIVINGSTONSNR\endcsname{\reviewed{\text{--}}}
\expandafter\def\csname GW231119_075248_CWBLIVINGSTONSNR\endcsname{\reviewed{\ensuremath{5.7}}}
\expandafter\def\csname GW231120_022103_CWBLIVINGSTONSNR\endcsname{\reviewed{\text{--}}}
\expandafter\def\csname GW231123_135430_CWBLIVINGSTONSNR\endcsname{\reviewed{\ensuremath{17.2}}}
\expandafter\def\csname GW231126_010928_CWBLIVINGSTONSNR\endcsname{\reviewed{\ensuremath{5.4}}}
\expandafter\def\csname GW231127_061546_CWBLIVINGSTONSNR\endcsname{\reviewed{\text{--}}}
\expandafter\def\csname GW231127_165300_CWBLIVINGSTONSNR\endcsname{\reviewed{\ensuremath{6.9}}}
\expandafter\def\csname GW231129_081745_CWBLIVINGSTONSNR\endcsname{\reviewed{\ensuremath{6.3}}}
\expandafter\def\csname GW231204_090648_CWBLIVINGSTONSNR\endcsname{\reviewed{\text{--}}}
\expandafter\def\csname GW231206_010629_CWBLIVINGSTONSNR\endcsname{\reviewed{\ensuremath{5.7}}}
\expandafter\def\csname GW231206_233134_CWBLIVINGSTONSNR\endcsname{\reviewed{\ensuremath{9.0}}}
\expandafter\def\csname GW231206_233901_CWBLIVINGSTONSNR\endcsname{\reviewed{\ensuremath{18.2}}}
\expandafter\def\csname GW231213_111417_CWBLIVINGSTONSNR\endcsname{\reviewed{\ensuremath{7.5}}}
\expandafter\def\csname GW231220_173406_CWBLIVINGSTONSNR\endcsname{\reviewed{\ensuremath{5.4}}}
\expandafter\def\csname GW231221_135041_CWBLIVINGSTONSNR\endcsname{\reviewed{\ensuremath{6.2}}}
\expandafter\def\csname GW231223_032836_CWBLIVINGSTONSNR\endcsname{\reviewed{\ensuremath{7.3}}}
\expandafter\def\csname GW231223_075055_CWBLIVINGSTONSNR\endcsname{\reviewed{\text{--}}}
\expandafter\def\csname GW231223_202619_CWBLIVINGSTONSNR\endcsname{\reviewed{\text{--}}}
\expandafter\def\csname GW231224_024321_CWBLIVINGSTONSNR\endcsname{\reviewed{\text{--}}}
\expandafter\def\csname GW231226_101520_CWBLIVINGSTONSNR\endcsname{\reviewed{\ensuremath{21.9}}}
\expandafter\def\csname GW231230_170116_CWBLIVINGSTONSNR\endcsname{\reviewed{\ensuremath{5.3}}}
\expandafter\def\csname GW231231_120147_CWBLIVINGSTONSNR\endcsname{\reviewed{\ensuremath{8.3}}}
\expandafter\def\csname GW231231_154016_CWBLIVINGSTONSNR\endcsname{\reviewed{\text{--}}}
\expandafter\def\csname GW240104_164932_CWBLIVINGSTONSNR\endcsname{\reviewed{\text{--}}}
\expandafter\def\csname GW240105_151143_CWBLIVINGSTONSNR\endcsname{\reviewed{\text{--}}}
\expandafter\def\csname GW240107_013215_CWBLIVINGSTONSNR\endcsname{\reviewed{\ensuremath{5.3}}}
\expandafter\def\csname GW240109_050431_CWBLIVINGSTONSNR\endcsname{\reviewed{\text{--}}}

\expandafter\def\csname GW230517_044807_CWBHANFORDSNR\endcsname{\reviewed{\text{--}}}
\expandafter\def\csname GW230518_125908_CWBHANFORDSNR\endcsname{\reviewed{\text{--}}}
\expandafter\def\csname GW230528_145129_CWBHANFORDSNR\endcsname{\reviewed{\text{--}}}
\expandafter\def\csname GW230529_181500_CWBHANFORDSNR\endcsname{\reviewed{\text{--}}}
\expandafter\def\csname GW230531_141100_CWBHANFORDSNR\endcsname{\reviewed{\text{--}}}
\expandafter\def\csname GW230601_224134_CWBHANFORDSNR\endcsname{\reviewed{\ensuremath{9.3}}}
\expandafter\def\csname GW230603_174756_CWBHANFORDSNR\endcsname{\reviewed{\text{--}}}
\expandafter\def\csname GW230605_065343_CWBHANFORDSNR\endcsname{\reviewed{\ensuremath{4.4}}}
\expandafter\def\csname GW230606_004305_CWBHANFORDSNR\endcsname{\reviewed{\ensuremath{9.1}}}
\expandafter\def\csname GW230606_024545_CWBHANFORDSNR\endcsname{\reviewed{\text{--}}}
\expandafter\def\csname GW230606_065320_CWBHANFORDSNR\endcsname{\reviewed{\text{--}}}
\expandafter\def\csname GW230608_205047_CWBHANFORDSNR\endcsname{\reviewed{\ensuremath{8.1}}}
\expandafter\def\csname GW230609_010824_CWBHANFORDSNR\endcsname{\reviewed{\ensuremath{6.0}}}
\expandafter\def\csname GW230609_064958_CWBHANFORDSNR\endcsname{\reviewed{\ensuremath{6.9}}}
\expandafter\def\csname GW230610_061439_CWBHANFORDSNR\endcsname{\reviewed{\text{--}}}
\expandafter\def\csname GW230615_160825_CWBHANFORDSNR\endcsname{\reviewed{\ensuremath{5.7}}}
\expandafter\def\csname GW230618_102550_CWBHANFORDSNR\endcsname{\reviewed{\text{--}}}
\expandafter\def\csname GW230624_113103_CWBHANFORDSNR\endcsname{\reviewed{\ensuremath{8.5}}}
\expandafter\def\csname GW230624_214944_CWBHANFORDSNR\endcsname{\reviewed{\text{--}}}
\expandafter\def\csname GW230625_211655_CWBHANFORDSNR\endcsname{\reviewed{\text{--}}}
\expandafter\def\csname GW230627_015337_CWBHANFORDSNR\endcsname{\reviewed{\ensuremath{21.4}}}
\expandafter\def\csname GW230628_231200_CWBHANFORDSNR\endcsname{\reviewed{\ensuremath{12.3}}}
\expandafter\def\csname GW230630_070659_CWBHANFORDSNR\endcsname{\reviewed{\text{--}}}
\expandafter\def\csname GW230630_125806_CWBHANFORDSNR\endcsname{\reviewed{\ensuremath{6.1}}}
\expandafter\def\csname GW230630_234532_CWBHANFORDSNR\endcsname{\reviewed{\text{--}}}
\expandafter\def\csname GW230702_162025_CWBHANFORDSNR\endcsname{\reviewed{\text{--}}}
\expandafter\def\csname GW230702_185453_CWBHANFORDSNR\endcsname{\reviewed{\ensuremath{7.1}}}
\expandafter\def\csname GW230704_021211_CWBHANFORDSNR\endcsname{\reviewed{\text{--}}}
\expandafter\def\csname GW230704_212616_CWBHANFORDSNR\endcsname{\reviewed{\ensuremath{5.6}}}
\expandafter\def\csname GW230706_104333_CWBHANFORDSNR\endcsname{\reviewed{\text{--}}}
\expandafter\def\csname GW230707_124047_CWBHANFORDSNR\endcsname{\reviewed{\ensuremath{8.4}}}
\expandafter\def\csname GW230708_053705_CWBHANFORDSNR\endcsname{\reviewed{\text{--}}}
\expandafter\def\csname GW230708_071859_CWBHANFORDSNR\endcsname{\reviewed{\ensuremath{6.6}}}
\expandafter\def\csname GW230708_230935_CWBHANFORDSNR\endcsname{\reviewed{\ensuremath{8.1}}}
\expandafter\def\csname GW230709_063445_CWBHANFORDSNR\endcsname{\reviewed{\ensuremath{5.4}}}
\expandafter\def\csname GW230709_122727_CWBHANFORDSNR\endcsname{\reviewed{\ensuremath{7.2}}}
\expandafter\def\csname GW230712_090405_CWBHANFORDSNR\endcsname{\reviewed{\ensuremath{5.8}}}
\expandafter\def\csname GW230717_102139_CWBHANFORDSNR\endcsname{\reviewed{\text{--}}}
\expandafter\def\csname GW230721_222634_CWBHANFORDSNR\endcsname{\reviewed{\ensuremath{5.5}}}
\expandafter\def\csname GW230723_084820_CWBHANFORDSNR\endcsname{\reviewed{\ensuremath{5.4}}}
\expandafter\def\csname GW230723_101834_CWBHANFORDSNR\endcsname{\reviewed{\text{--}}}
\expandafter\def\csname GW230726_002940_CWBHANFORDSNR\endcsname{\reviewed{\text{--}}}
\expandafter\def\csname GW230728_083628_CWBHANFORDSNR\endcsname{\reviewed{\text{--}}}
\expandafter\def\csname GW230729_082317_CWBHANFORDSNR\endcsname{\reviewed{\text{--}}}
\expandafter\def\csname GW230731_215307_CWBHANFORDSNR\endcsname{\reviewed{\text{--}}}
\expandafter\def\csname GW230803_033412_CWBHANFORDSNR\endcsname{\reviewed{\ensuremath{7.1}}}
\expandafter\def\csname GW230805_034249_CWBHANFORDSNR\endcsname{\reviewed{\ensuremath{6.3}}}
\expandafter\def\csname GW230806_204041_CWBHANFORDSNR\endcsname{\reviewed{\ensuremath{7.0}}}
\expandafter\def\csname GW230807_205045_CWBHANFORDSNR\endcsname{\reviewed{\ensuremath{6.3}}}
\expandafter\def\csname GW230811_032116_CWBHANFORDSNR\endcsname{\reviewed{\ensuremath{9.0}}}
\expandafter\def\csname GW230814_061920_CWBHANFORDSNR\endcsname{\reviewed{\ensuremath{8.8}}}
\expandafter\def\csname GW230814_230901_CWBHANFORDSNR\endcsname{\reviewed{\text{--}}}
\expandafter\def\csname GW230817_212349_CWBHANFORDSNR\endcsname{\reviewed{\text{--}}}
\expandafter\def\csname GW230819_171910_CWBHANFORDSNR\endcsname{\reviewed{\ensuremath{7.3}}}
\expandafter\def\csname GW230820_212515_CWBHANFORDSNR\endcsname{\reviewed{\ensuremath{5.9}}}
\expandafter\def\csname GW230822_230337_CWBHANFORDSNR\endcsname{\reviewed{\ensuremath{4.6}}}
\expandafter\def\csname GW230823_142524_CWBHANFORDSNR\endcsname{\reviewed{\text{--}}}
\expandafter\def\csname GW230824_033047_CWBHANFORDSNR\endcsname{\reviewed{\ensuremath{7.8}}}
\expandafter\def\csname GW230824_135331_CWBHANFORDSNR\endcsname{\reviewed{\ensuremath{5.8}}}
\expandafter\def\csname GW230825_041334_CWBHANFORDSNR\endcsname{\reviewed{\ensuremath{6.3}}}
\expandafter\def\csname GW230830_064744_CWBHANFORDSNR\endcsname{\reviewed{\text{--}}}
\expandafter\def\csname GW230831_015414_CWBHANFORDSNR\endcsname{\reviewed{\ensuremath{5.6}}}
\expandafter\def\csname GW230831_134621_CWBHANFORDSNR\endcsname{\reviewed{\text{--}}}
\expandafter\def\csname GW230902_122814_CWBHANFORDSNR\endcsname{\reviewed{\ensuremath{5.9}}}
\expandafter\def\csname GW230902_150325_CWBHANFORDSNR\endcsname{\reviewed{\text{--}}}
\expandafter\def\csname GW230902_172430_CWBHANFORDSNR\endcsname{\reviewed{\text{--}}}
\expandafter\def\csname GW230902_224555_CWBHANFORDSNR\endcsname{\reviewed{\text{--}}}
\expandafter\def\csname GW230904_051013_CWBHANFORDSNR\endcsname{\reviewed{\text{--}}}
\expandafter\def\csname GW230904_152545_CWBHANFORDSNR\endcsname{\reviewed{\text{--}}}
\expandafter\def\csname GW230911_195324_CWBHANFORDSNR\endcsname{\reviewed{\text{--}}}
\expandafter\def\csname GW230914_111401_CWBHANFORDSNR\endcsname{\reviewed{\ensuremath{10.7}}}
\expandafter\def\csname GW230919_215712_CWBHANFORDSNR\endcsname{\reviewed{\ensuremath{12.6}}}
\expandafter\def\csname GW230920_064709_CWBHANFORDSNR\endcsname{\reviewed{\text{--}}}
\expandafter\def\csname GW230920_071124_CWBHANFORDSNR\endcsname{\reviewed{\ensuremath{8.0}}}
\expandafter\def\csname GW230922_020344_CWBHANFORDSNR\endcsname{\reviewed{\ensuremath{8.9}}}
\expandafter\def\csname GW230922_040658_CWBHANFORDSNR\endcsname{\reviewed{\ensuremath{8.8}}}
\expandafter\def\csname GW230924_124453_CWBHANFORDSNR\endcsname{\reviewed{\ensuremath{8.6}}}
\expandafter\def\csname GW230925_143957_CWBHANFORDSNR\endcsname{\reviewed{\ensuremath{5.8}}}
\expandafter\def\csname GW230927_043729_CWBHANFORDSNR\endcsname{\reviewed{\ensuremath{9.1}}}
\expandafter\def\csname GW230927_153832_CWBHANFORDSNR\endcsname{\reviewed{\ensuremath{13.5}}}
\expandafter\def\csname GW230928_215827_CWBHANFORDSNR\endcsname{\reviewed{\ensuremath{7.8}}}
\expandafter\def\csname GW230930_110730_CWBHANFORDSNR\endcsname{\reviewed{\ensuremath{6.4}}}
\expandafter\def\csname GW231001_140220_CWBHANFORDSNR\endcsname{\reviewed{\ensuremath{8.6}}}
\expandafter\def\csname GW231002_143916_CWBHANFORDSNR\endcsname{\reviewed{\text{--}}}
\expandafter\def\csname GW231004_232346_CWBHANFORDSNR\endcsname{\reviewed{\ensuremath{5.2}}}
\expandafter\def\csname GW231005_021030_CWBHANFORDSNR\endcsname{\reviewed{\ensuremath{7.1}}}
\expandafter\def\csname GW231005_091549_CWBHANFORDSNR\endcsname{\reviewed{\ensuremath{8.2}}}
\expandafter\def\csname GW231005_144455_CWBHANFORDSNR\endcsname{\reviewed{\text{--}}}
\expandafter\def\csname GW231007_134720_CWBHANFORDSNR\endcsname{\reviewed{\text{--}}}
\expandafter\def\csname GW231008_142521_CWBHANFORDSNR\endcsname{\reviewed{\text{--}}}
\expandafter\def\csname GW231013_135504_CWBHANFORDSNR\endcsname{\reviewed{\text{--}}}
\expandafter\def\csname GW231014_040532_CWBHANFORDSNR\endcsname{\reviewed{\ensuremath{5.5}}}
\expandafter\def\csname GW231018_233037_CWBHANFORDSNR\endcsname{\reviewed{\text{--}}}
\expandafter\def\csname GW231020_142947_CWBHANFORDSNR\endcsname{\reviewed{\text{--}}}
\expandafter\def\csname GW231024_023603_CWBHANFORDSNR\endcsname{\reviewed{\text{--}}}
\expandafter\def\csname GW231025_142306_CWBHANFORDSNR\endcsname{\reviewed{\ensuremath{4.6}}}
\expandafter\def\csname GW231026_130704_CWBHANFORDSNR\endcsname{\reviewed{\text{--}}}
\expandafter\def\csname GW231028_153006_CWBHANFORDSNR\endcsname{\reviewed{\ensuremath{14.1}}}
\expandafter\def\csname GW231029_111508_CWBHANFORDSNR\endcsname{\reviewed{\text{--}}}
\expandafter\def\csname GW231102_052214_CWBHANFORDSNR\endcsname{\reviewed{\ensuremath{6.2}}}
\expandafter\def\csname GW231102_071736_CWBHANFORDSNR\endcsname{\reviewed{\ensuremath{11.0}}}
\expandafter\def\csname GW231102_232433_CWBHANFORDSNR\endcsname{\reviewed{\text{--}}}
\expandafter\def\csname GW231104_133418_CWBHANFORDSNR\endcsname{\reviewed{\text{--}}}
\expandafter\def\csname GW231108_125142_CWBHANFORDSNR\endcsname{\reviewed{\ensuremath{8.1}}}
\expandafter\def\csname GW231110_040320_CWBHANFORDSNR\endcsname{\reviewed{\text{--}}}
\expandafter\def\csname GW231113_062050_CWBHANFORDSNR\endcsname{\reviewed{\text{--}}}
\expandafter\def\csname GW231113_112825_CWBHANFORDSNR\endcsname{\reviewed{\text{--}}}
\expandafter\def\csname GW231113_122623_CWBHANFORDSNR\endcsname{\reviewed{\text{--}}}
\expandafter\def\csname GW231113_150041_CWBHANFORDSNR\endcsname{\reviewed{\ensuremath{6.6}}}
\expandafter\def\csname GW231113_200417_CWBHANFORDSNR\endcsname{\reviewed{\text{--}}}
\expandafter\def\csname GW231114_043211_CWBHANFORDSNR\endcsname{\reviewed{\text{--}}}
\expandafter\def\csname GW231118_005626_CWBHANFORDSNR\endcsname{\reviewed{\text{--}}}
\expandafter\def\csname GW231118_071402_CWBHANFORDSNR\endcsname{\reviewed{\ensuremath{6.0}}}
\expandafter\def\csname GW231118_090602_CWBHANFORDSNR\endcsname{\reviewed{\text{--}}}
\expandafter\def\csname GW231119_075248_CWBHANFORDSNR\endcsname{\reviewed{\ensuremath{5.4}}}
\expandafter\def\csname GW231120_022103_CWBHANFORDSNR\endcsname{\reviewed{\text{--}}}
\expandafter\def\csname GW231123_135430_CWBHANFORDSNR\endcsname{\reviewed{\ensuremath{13.3}}}
\expandafter\def\csname GW231126_010928_CWBHANFORDSNR\endcsname{\reviewed{\ensuremath{7.3}}}
\expandafter\def\csname GW231127_061546_CWBHANFORDSNR\endcsname{\reviewed{\text{--}}}
\expandafter\def\csname GW231127_165300_CWBHANFORDSNR\endcsname{\reviewed{\ensuremath{7.2}}}
\expandafter\def\csname GW231129_081745_CWBHANFORDSNR\endcsname{\reviewed{\ensuremath{7.0}}}
\expandafter\def\csname GW231204_090648_CWBHANFORDSNR\endcsname{\reviewed{\text{--}}}
\expandafter\def\csname GW231206_010629_CWBHANFORDSNR\endcsname{\reviewed{\ensuremath{7.9}}}
\expandafter\def\csname GW231206_233134_CWBHANFORDSNR\endcsname{\reviewed{\ensuremath{9.1}}}
\expandafter\def\csname GW231206_233901_CWBHANFORDSNR\endcsname{\reviewed{\ensuremath{12.2}}}
\expandafter\def\csname GW231213_111417_CWBHANFORDSNR\endcsname{\reviewed{\ensuremath{6.6}}}
\expandafter\def\csname GW231220_173406_CWBHANFORDSNR\endcsname{\reviewed{\ensuremath{5.7}}}
\expandafter\def\csname GW231221_135041_CWBHANFORDSNR\endcsname{\reviewed{\ensuremath{7.8}}}
\expandafter\def\csname GW231223_032836_CWBHANFORDSNR\endcsname{\reviewed{\ensuremath{7.2}}}
\expandafter\def\csname GW231223_075055_CWBHANFORDSNR\endcsname{\reviewed{\text{--}}}
\expandafter\def\csname GW231223_202619_CWBHANFORDSNR\endcsname{\reviewed{\text{--}}}
\expandafter\def\csname GW231224_024321_CWBHANFORDSNR\endcsname{\reviewed{\text{--}}}
\expandafter\def\csname GW231226_101520_CWBHANFORDSNR\endcsname{\reviewed{\ensuremath{26.9}}}
\expandafter\def\csname GW231230_170116_CWBHANFORDSNR\endcsname{\reviewed{\ensuremath{6.3}}}
\expandafter\def\csname GW231231_120147_CWBHANFORDSNR\endcsname{\reviewed{\ensuremath{7.6}}}
\expandafter\def\csname GW231231_154016_CWBHANFORDSNR\endcsname{\reviewed{\text{--}}}
\expandafter\def\csname GW240104_164932_CWBHANFORDSNR\endcsname{\reviewed{\text{--}}}
\expandafter\def\csname GW240105_151143_CWBHANFORDSNR\endcsname{\reviewed{\text{--}}}
\expandafter\def\csname GW240107_013215_CWBHANFORDSNR\endcsname{\reviewed{\ensuremath{7.8}}}
\expandafter\def\csname GW240109_050431_CWBHANFORDSNR\endcsname{\reviewed{\text{--}}}

\expandafter\def\csname GW230517_044807_CWBVIRGOSNR\endcsname{\reviewed{\text{--}}}
\expandafter\def\csname GW230518_125908_CWBVIRGOSNR\endcsname{\reviewed{\text{--}}}
\expandafter\def\csname GW230528_145129_CWBVIRGOSNR\endcsname{\reviewed{\text{--}}}
\expandafter\def\csname GW230529_181500_CWBVIRGOSNR\endcsname{\reviewed{\text{--}}}
\expandafter\def\csname GW230531_141100_CWBVIRGOSNR\endcsname{\reviewed{\text{--}}}
\expandafter\def\csname GW230601_224134_CWBVIRGOSNR\endcsname{\reviewed{\text{--}}}
\expandafter\def\csname GW230603_174756_CWBVIRGOSNR\endcsname{\reviewed{\text{--}}}
\expandafter\def\csname GW230605_065343_CWBVIRGOSNR\endcsname{\reviewed{\text{--}}}
\expandafter\def\csname GW230606_004305_CWBVIRGOSNR\endcsname{\reviewed{\text{--}}}
\expandafter\def\csname GW230606_024545_CWBVIRGOSNR\endcsname{\reviewed{\text{--}}}
\expandafter\def\csname GW230606_065320_CWBVIRGOSNR\endcsname{\reviewed{\text{--}}}
\expandafter\def\csname GW230608_205047_CWBVIRGOSNR\endcsname{\reviewed{\text{--}}}
\expandafter\def\csname GW230609_010824_CWBVIRGOSNR\endcsname{\reviewed{\text{--}}}
\expandafter\def\csname GW230609_064958_CWBVIRGOSNR\endcsname{\reviewed{\text{--}}}
\expandafter\def\csname GW230610_061439_CWBVIRGOSNR\endcsname{\reviewed{\text{--}}}
\expandafter\def\csname GW230615_160825_CWBVIRGOSNR\endcsname{\reviewed{\text{--}}}
\expandafter\def\csname GW230618_102550_CWBVIRGOSNR\endcsname{\reviewed{\text{--}}}
\expandafter\def\csname GW230624_113103_CWBVIRGOSNR\endcsname{\reviewed{\text{--}}}
\expandafter\def\csname GW230624_214944_CWBVIRGOSNR\endcsname{\reviewed{\text{--}}}
\expandafter\def\csname GW230625_211655_CWBVIRGOSNR\endcsname{\reviewed{\text{--}}}
\expandafter\def\csname GW230627_015337_CWBVIRGOSNR\endcsname{\reviewed{\text{--}}}
\expandafter\def\csname GW230628_231200_CWBVIRGOSNR\endcsname{\reviewed{\text{--}}}
\expandafter\def\csname GW230630_070659_CWBVIRGOSNR\endcsname{\reviewed{\text{--}}}
\expandafter\def\csname GW230630_125806_CWBVIRGOSNR\endcsname{\reviewed{\text{--}}}
\expandafter\def\csname GW230630_234532_CWBVIRGOSNR\endcsname{\reviewed{\text{--}}}
\expandafter\def\csname GW230702_162025_CWBVIRGOSNR\endcsname{\reviewed{\text{--}}}
\expandafter\def\csname GW230702_185453_CWBVIRGOSNR\endcsname{\reviewed{\text{--}}}
\expandafter\def\csname GW230704_021211_CWBVIRGOSNR\endcsname{\reviewed{\text{--}}}
\expandafter\def\csname GW230704_212616_CWBVIRGOSNR\endcsname{\reviewed{\text{--}}}
\expandafter\def\csname GW230706_104333_CWBVIRGOSNR\endcsname{\reviewed{\text{--}}}
\expandafter\def\csname GW230707_124047_CWBVIRGOSNR\endcsname{\reviewed{\text{--}}}
\expandafter\def\csname GW230708_053705_CWBVIRGOSNR\endcsname{\reviewed{\text{--}}}
\expandafter\def\csname GW230708_071859_CWBVIRGOSNR\endcsname{\reviewed{\text{--}}}
\expandafter\def\csname GW230708_230935_CWBVIRGOSNR\endcsname{\reviewed{\text{--}}}
\expandafter\def\csname GW230709_063445_CWBVIRGOSNR\endcsname{\reviewed{\text{--}}}
\expandafter\def\csname GW230709_122727_CWBVIRGOSNR\endcsname{\reviewed{\text{--}}}
\expandafter\def\csname GW230712_090405_CWBVIRGOSNR\endcsname{\reviewed{\text{--}}}
\expandafter\def\csname GW230717_102139_CWBVIRGOSNR\endcsname{\reviewed{\text{--}}}
\expandafter\def\csname GW230721_222634_CWBVIRGOSNR\endcsname{\reviewed{\text{--}}}
\expandafter\def\csname GW230723_084820_CWBVIRGOSNR\endcsname{\reviewed{\text{--}}}
\expandafter\def\csname GW230723_101834_CWBVIRGOSNR\endcsname{\reviewed{\text{--}}}
\expandafter\def\csname GW230726_002940_CWBVIRGOSNR\endcsname{\reviewed{\text{--}}}
\expandafter\def\csname GW230728_083628_CWBVIRGOSNR\endcsname{\reviewed{\text{--}}}
\expandafter\def\csname GW230729_082317_CWBVIRGOSNR\endcsname{\reviewed{\text{--}}}
\expandafter\def\csname GW230731_215307_CWBVIRGOSNR\endcsname{\reviewed{\text{--}}}
\expandafter\def\csname GW230803_033412_CWBVIRGOSNR\endcsname{\reviewed{\text{--}}}
\expandafter\def\csname GW230805_034249_CWBVIRGOSNR\endcsname{\reviewed{\text{--}}}
\expandafter\def\csname GW230806_204041_CWBVIRGOSNR\endcsname{\reviewed{\text{--}}}
\expandafter\def\csname GW230807_205045_CWBVIRGOSNR\endcsname{\reviewed{\text{--}}}
\expandafter\def\csname GW230811_032116_CWBVIRGOSNR\endcsname{\reviewed{\text{--}}}
\expandafter\def\csname GW230814_061920_CWBVIRGOSNR\endcsname{\reviewed{\text{--}}}
\expandafter\def\csname GW230814_230901_CWBVIRGOSNR\endcsname{\reviewed{\text{--}}}
\expandafter\def\csname GW230817_212349_CWBVIRGOSNR\endcsname{\reviewed{\text{--}}}
\expandafter\def\csname GW230819_171910_CWBVIRGOSNR\endcsname{\reviewed{\text{--}}}
\expandafter\def\csname GW230820_212515_CWBVIRGOSNR\endcsname{\reviewed{\text{--}}}
\expandafter\def\csname GW230822_230337_CWBVIRGOSNR\endcsname{\reviewed{\text{--}}}
\expandafter\def\csname GW230823_142524_CWBVIRGOSNR\endcsname{\reviewed{\text{--}}}
\expandafter\def\csname GW230824_033047_CWBVIRGOSNR\endcsname{\reviewed{\text{--}}}
\expandafter\def\csname GW230824_135331_CWBVIRGOSNR\endcsname{\reviewed{\text{--}}}
\expandafter\def\csname GW230825_041334_CWBVIRGOSNR\endcsname{\reviewed{\text{--}}}
\expandafter\def\csname GW230830_064744_CWBVIRGOSNR\endcsname{\reviewed{\text{--}}}
\expandafter\def\csname GW230831_015414_CWBVIRGOSNR\endcsname{\reviewed{\text{--}}}
\expandafter\def\csname GW230831_134621_CWBVIRGOSNR\endcsname{\reviewed{\text{--}}}
\expandafter\def\csname GW230902_122814_CWBVIRGOSNR\endcsname{\reviewed{\text{--}}}
\expandafter\def\csname GW230902_150325_CWBVIRGOSNR\endcsname{\reviewed{\text{--}}}
\expandafter\def\csname GW230902_172430_CWBVIRGOSNR\endcsname{\reviewed{\text{--}}}
\expandafter\def\csname GW230902_224555_CWBVIRGOSNR\endcsname{\reviewed{\text{--}}}
\expandafter\def\csname GW230904_051013_CWBVIRGOSNR\endcsname{\reviewed{\text{--}}}
\expandafter\def\csname GW230904_152545_CWBVIRGOSNR\endcsname{\reviewed{\text{--}}}
\expandafter\def\csname GW230911_195324_CWBVIRGOSNR\endcsname{\reviewed{\text{--}}}
\expandafter\def\csname GW230914_111401_CWBVIRGOSNR\endcsname{\reviewed{\text{--}}}
\expandafter\def\csname GW230919_215712_CWBVIRGOSNR\endcsname{\reviewed{\text{--}}}
\expandafter\def\csname GW230920_064709_CWBVIRGOSNR\endcsname{\reviewed{\text{--}}}
\expandafter\def\csname GW230920_071124_CWBVIRGOSNR\endcsname{\reviewed{\text{--}}}
\expandafter\def\csname GW230922_020344_CWBVIRGOSNR\endcsname{\reviewed{\text{--}}}
\expandafter\def\csname GW230922_040658_CWBVIRGOSNR\endcsname{\reviewed{\text{--}}}
\expandafter\def\csname GW230924_124453_CWBVIRGOSNR\endcsname{\reviewed{\text{--}}}
\expandafter\def\csname GW230925_143957_CWBVIRGOSNR\endcsname{\reviewed{\text{--}}}
\expandafter\def\csname GW230927_043729_CWBVIRGOSNR\endcsname{\reviewed{\text{--}}}
\expandafter\def\csname GW230927_153832_CWBVIRGOSNR\endcsname{\reviewed{\text{--}}}
\expandafter\def\csname GW230928_215827_CWBVIRGOSNR\endcsname{\reviewed{\text{--}}}
\expandafter\def\csname GW230930_110730_CWBVIRGOSNR\endcsname{\reviewed{\text{--}}}
\expandafter\def\csname GW231001_140220_CWBVIRGOSNR\endcsname{\reviewed{\text{--}}}
\expandafter\def\csname GW231002_143916_CWBVIRGOSNR\endcsname{\reviewed{\text{--}}}
\expandafter\def\csname GW231004_232346_CWBVIRGOSNR\endcsname{\reviewed{\text{--}}}
\expandafter\def\csname GW231005_021030_CWBVIRGOSNR\endcsname{\reviewed{\text{--}}}
\expandafter\def\csname GW231005_091549_CWBVIRGOSNR\endcsname{\reviewed{\text{--}}}
\expandafter\def\csname GW231005_144455_CWBVIRGOSNR\endcsname{\reviewed{\text{--}}}
\expandafter\def\csname GW231007_134720_CWBVIRGOSNR\endcsname{\reviewed{\text{--}}}
\expandafter\def\csname GW231008_142521_CWBVIRGOSNR\endcsname{\reviewed{\text{--}}}
\expandafter\def\csname GW231013_135504_CWBVIRGOSNR\endcsname{\reviewed{\text{--}}}
\expandafter\def\csname GW231014_040532_CWBVIRGOSNR\endcsname{\reviewed{\text{--}}}
\expandafter\def\csname GW231018_233037_CWBVIRGOSNR\endcsname{\reviewed{\text{--}}}
\expandafter\def\csname GW231020_142947_CWBVIRGOSNR\endcsname{\reviewed{\text{--}}}
\expandafter\def\csname GW231024_023603_CWBVIRGOSNR\endcsname{\reviewed{\text{--}}}
\expandafter\def\csname GW231025_142306_CWBVIRGOSNR\endcsname{\reviewed{\text{--}}}
\expandafter\def\csname GW231026_130704_CWBVIRGOSNR\endcsname{\reviewed{\text{--}}}
\expandafter\def\csname GW231028_153006_CWBVIRGOSNR\endcsname{\reviewed{\text{--}}}
\expandafter\def\csname GW231029_111508_CWBVIRGOSNR\endcsname{\reviewed{\text{--}}}
\expandafter\def\csname GW231102_052214_CWBVIRGOSNR\endcsname{\reviewed{\text{--}}}
\expandafter\def\csname GW231102_071736_CWBVIRGOSNR\endcsname{\reviewed{\text{--}}}
\expandafter\def\csname GW231102_232433_CWBVIRGOSNR\endcsname{\reviewed{\text{--}}}
\expandafter\def\csname GW231104_133418_CWBVIRGOSNR\endcsname{\reviewed{\text{--}}}
\expandafter\def\csname GW231108_125142_CWBVIRGOSNR\endcsname{\reviewed{\text{--}}}
\expandafter\def\csname GW231110_040320_CWBVIRGOSNR\endcsname{\reviewed{\text{--}}}
\expandafter\def\csname GW231113_062050_CWBVIRGOSNR\endcsname{\reviewed{\text{--}}}
\expandafter\def\csname GW231113_112825_CWBVIRGOSNR\endcsname{\reviewed{\text{--}}}
\expandafter\def\csname GW231113_122623_CWBVIRGOSNR\endcsname{\reviewed{\text{--}}}
\expandafter\def\csname GW231113_150041_CWBVIRGOSNR\endcsname{\reviewed{\text{--}}}
\expandafter\def\csname GW231113_200417_CWBVIRGOSNR\endcsname{\reviewed{\text{--}}}
\expandafter\def\csname GW231114_043211_CWBVIRGOSNR\endcsname{\reviewed{\text{--}}}
\expandafter\def\csname GW231118_005626_CWBVIRGOSNR\endcsname{\reviewed{\text{--}}}
\expandafter\def\csname GW231118_071402_CWBVIRGOSNR\endcsname{\reviewed{\text{--}}}
\expandafter\def\csname GW231118_090602_CWBVIRGOSNR\endcsname{\reviewed{\text{--}}}
\expandafter\def\csname GW231119_075248_CWBVIRGOSNR\endcsname{\reviewed{\text{--}}}
\expandafter\def\csname GW231120_022103_CWBVIRGOSNR\endcsname{\reviewed{\text{--}}}
\expandafter\def\csname GW231123_135430_CWBVIRGOSNR\endcsname{\reviewed{\text{--}}}
\expandafter\def\csname GW231126_010928_CWBVIRGOSNR\endcsname{\reviewed{\text{--}}}
\expandafter\def\csname GW231127_061546_CWBVIRGOSNR\endcsname{\reviewed{\text{--}}}
\expandafter\def\csname GW231127_165300_CWBVIRGOSNR\endcsname{\reviewed{\text{--}}}
\expandafter\def\csname GW231129_081745_CWBVIRGOSNR\endcsname{\reviewed{\text{--}}}
\expandafter\def\csname GW231204_090648_CWBVIRGOSNR\endcsname{\reviewed{\text{--}}}
\expandafter\def\csname GW231206_010629_CWBVIRGOSNR\endcsname{\reviewed{\text{--}}}
\expandafter\def\csname GW231206_233134_CWBVIRGOSNR\endcsname{\reviewed{\text{--}}}
\expandafter\def\csname GW231206_233901_CWBVIRGOSNR\endcsname{\reviewed{\text{--}}}
\expandafter\def\csname GW231213_111417_CWBVIRGOSNR\endcsname{\reviewed{\text{--}}}
\expandafter\def\csname GW231220_173406_CWBVIRGOSNR\endcsname{\reviewed{\text{--}}}
\expandafter\def\csname GW231221_135041_CWBVIRGOSNR\endcsname{\reviewed{\text{--}}}
\expandafter\def\csname GW231223_032836_CWBVIRGOSNR\endcsname{\reviewed{\text{--}}}
\expandafter\def\csname GW231223_075055_CWBVIRGOSNR\endcsname{\reviewed{\text{--}}}
\expandafter\def\csname GW231223_202619_CWBVIRGOSNR\endcsname{\reviewed{\text{--}}}
\expandafter\def\csname GW231224_024321_CWBVIRGOSNR\endcsname{\reviewed{\text{--}}}
\expandafter\def\csname GW231226_101520_CWBVIRGOSNR\endcsname{\reviewed{\text{--}}}
\expandafter\def\csname GW231230_170116_CWBVIRGOSNR\endcsname{\reviewed{\text{--}}}
\expandafter\def\csname GW231231_120147_CWBVIRGOSNR\endcsname{\reviewed{\text{--}}}
\expandafter\def\csname GW231231_154016_CWBVIRGOSNR\endcsname{\reviewed{\text{--}}}
\expandafter\def\csname GW240104_164932_CWBVIRGOSNR\endcsname{\reviewed{\text{--}}}
\expandafter\def\csname GW240105_151143_CWBVIRGOSNR\endcsname{\reviewed{\text{--}}}
\expandafter\def\csname GW240107_013215_CWBVIRGOSNR\endcsname{\reviewed{\text{--}}}
\expandafter\def\csname GW240109_050431_CWBVIRGOSNR\endcsname{\reviewed{\text{--}}}

\expandafter\def\csname GW230517_044807_CWBMEETSFARTHRESH\endcsname{\reviewed{}}
\expandafter\def\csname GW230518_125908_CWBMEETSFARTHRESH\endcsname{\reviewed{}}
\expandafter\def\csname GW230528_145129_CWBMEETSFARTHRESH\endcsname{\reviewed{}}
\expandafter\def\csname GW230529_181500_CWBMEETSFARTHRESH\endcsname{\reviewed{}}
\expandafter\def\csname GW230531_141100_CWBMEETSFARTHRESH\endcsname{\reviewed{}}
\expandafter\def\csname GW230601_224134_CWBMEETSFARTHRESH\endcsname{\reviewed{}}
\expandafter\def\csname GW230603_174756_CWBMEETSFARTHRESH\endcsname{\reviewed{}}
\expandafter\def\csname GW230605_065343_CWBMEETSFARTHRESH\endcsname{\reviewed{\it }}
\expandafter\def\csname GW230606_004305_CWBMEETSFARTHRESH\endcsname{\reviewed{}}
\expandafter\def\csname GW230606_024545_CWBMEETSFARTHRESH\endcsname{\reviewed{}}
\expandafter\def\csname GW230606_065320_CWBMEETSFARTHRESH\endcsname{\reviewed{}}
\expandafter\def\csname GW230608_205047_CWBMEETSFARTHRESH\endcsname{\reviewed{}}
\expandafter\def\csname GW230609_010824_CWBMEETSFARTHRESH\endcsname{\reviewed{\it }}
\expandafter\def\csname GW230609_064958_CWBMEETSFARTHRESH\endcsname{\reviewed{}}
\expandafter\def\csname GW230610_061439_CWBMEETSFARTHRESH\endcsname{\reviewed{}}
\expandafter\def\csname GW230615_160825_CWBMEETSFARTHRESH\endcsname{\reviewed{\it }}
\expandafter\def\csname GW230618_102550_CWBMEETSFARTHRESH\endcsname{\reviewed{}}
\expandafter\def\csname GW230624_113103_CWBMEETSFARTHRESH\endcsname{\reviewed{}}
\expandafter\def\csname GW230624_214944_CWBMEETSFARTHRESH\endcsname{\reviewed{}}
\expandafter\def\csname GW230625_211655_CWBMEETSFARTHRESH\endcsname{\reviewed{}}
\expandafter\def\csname GW230627_015337_CWBMEETSFARTHRESH\endcsname{\reviewed{}}
\expandafter\def\csname GW230628_231200_CWBMEETSFARTHRESH\endcsname{\reviewed{}}
\expandafter\def\csname GW230630_070659_CWBMEETSFARTHRESH\endcsname{\reviewed{}}
\expandafter\def\csname GW230630_125806_CWBMEETSFARTHRESH\endcsname{\reviewed{}}
\expandafter\def\csname GW230630_234532_CWBMEETSFARTHRESH\endcsname{\reviewed{}}
\expandafter\def\csname GW230702_162025_CWBMEETSFARTHRESH\endcsname{\reviewed{}}
\expandafter\def\csname GW230702_185453_CWBMEETSFARTHRESH\endcsname{\reviewed{}}
\expandafter\def\csname GW230704_021211_CWBMEETSFARTHRESH\endcsname{\reviewed{}}
\expandafter\def\csname GW230704_212616_CWBMEETSFARTHRESH\endcsname{\reviewed{\it }}
\expandafter\def\csname GW230706_104333_CWBMEETSFARTHRESH\endcsname{\reviewed{}}
\expandafter\def\csname GW230707_124047_CWBMEETSFARTHRESH\endcsname{\reviewed{}}
\expandafter\def\csname GW230708_053705_CWBMEETSFARTHRESH\endcsname{\reviewed{}}
\expandafter\def\csname GW230708_071859_CWBMEETSFARTHRESH\endcsname{\reviewed{\it }}
\expandafter\def\csname GW230708_230935_CWBMEETSFARTHRESH\endcsname{\reviewed{\it }}
\expandafter\def\csname GW230709_063445_CWBMEETSFARTHRESH\endcsname{\reviewed{\it }}
\expandafter\def\csname GW230709_122727_CWBMEETSFARTHRESH\endcsname{\reviewed{}}
\expandafter\def\csname GW230712_090405_CWBMEETSFARTHRESH\endcsname{\reviewed{}}
\expandafter\def\csname GW230717_102139_CWBMEETSFARTHRESH\endcsname{\reviewed{}}
\expandafter\def\csname GW230721_222634_CWBMEETSFARTHRESH\endcsname{\reviewed{\it }}
\expandafter\def\csname GW230723_084820_CWBMEETSFARTHRESH\endcsname{\reviewed{\it }}
\expandafter\def\csname GW230723_101834_CWBMEETSFARTHRESH\endcsname{\reviewed{}}
\expandafter\def\csname GW230726_002940_CWBMEETSFARTHRESH\endcsname{\reviewed{}}
\expandafter\def\csname GW230728_083628_CWBMEETSFARTHRESH\endcsname{\reviewed{}}
\expandafter\def\csname GW230729_082317_CWBMEETSFARTHRESH\endcsname{\reviewed{}}
\expandafter\def\csname GW230731_215307_CWBMEETSFARTHRESH\endcsname{\reviewed{}}
\expandafter\def\csname GW230803_033412_CWBMEETSFARTHRESH\endcsname{\reviewed{\it }}
\expandafter\def\csname GW230805_034249_CWBMEETSFARTHRESH\endcsname{\reviewed{\it }}
\expandafter\def\csname GW230806_204041_CWBMEETSFARTHRESH\endcsname{\reviewed{}}
\expandafter\def\csname GW230807_205045_CWBMEETSFARTHRESH\endcsname{\reviewed{\it }}
\expandafter\def\csname GW230811_032116_CWBMEETSFARTHRESH\endcsname{\reviewed{}}
\expandafter\def\csname GW230814_061920_CWBMEETSFARTHRESH\endcsname{\reviewed{}}
\expandafter\def\csname GW230814_230901_CWBMEETSFARTHRESH\endcsname{\reviewed{}}
\expandafter\def\csname GW230817_212349_CWBMEETSFARTHRESH\endcsname{\reviewed{}}
\expandafter\def\csname GW230819_171910_CWBMEETSFARTHRESH\endcsname{\reviewed{}}
\expandafter\def\csname GW230820_212515_CWBMEETSFARTHRESH\endcsname{\reviewed{\it }}
\expandafter\def\csname GW230822_230337_CWBMEETSFARTHRESH\endcsname{\reviewed{\it }}
\expandafter\def\csname GW230823_142524_CWBMEETSFARTHRESH\endcsname{\reviewed{}}
\expandafter\def\csname GW230824_033047_CWBMEETSFARTHRESH\endcsname{\reviewed{}}
\expandafter\def\csname GW230824_135331_CWBMEETSFARTHRESH\endcsname{\reviewed{\it }}
\expandafter\def\csname GW230825_041334_CWBMEETSFARTHRESH\endcsname{\reviewed{\it }}
\expandafter\def\csname GW230830_064744_CWBMEETSFARTHRESH\endcsname{\reviewed{}}
\expandafter\def\csname GW230831_015414_CWBMEETSFARTHRESH\endcsname{\reviewed{\it }}
\expandafter\def\csname GW230831_134621_CWBMEETSFARTHRESH\endcsname{\reviewed{}}
\expandafter\def\csname GW230902_122814_CWBMEETSFARTHRESH\endcsname{\reviewed{\it }}
\expandafter\def\csname GW230902_150325_CWBMEETSFARTHRESH\endcsname{\reviewed{}}
\expandafter\def\csname GW230902_172430_CWBMEETSFARTHRESH\endcsname{\reviewed{}}
\expandafter\def\csname GW230902_224555_CWBMEETSFARTHRESH\endcsname{\reviewed{}}
\expandafter\def\csname GW230904_051013_CWBMEETSFARTHRESH\endcsname{\reviewed{}}
\expandafter\def\csname GW230904_152545_CWBMEETSFARTHRESH\endcsname{\reviewed{}}
\expandafter\def\csname GW230911_195324_CWBMEETSFARTHRESH\endcsname{\reviewed{}}
\expandafter\def\csname GW230914_111401_CWBMEETSFARTHRESH\endcsname{\reviewed{}}
\expandafter\def\csname GW230919_215712_CWBMEETSFARTHRESH\endcsname{\reviewed{}}
\expandafter\def\csname GW230920_064709_CWBMEETSFARTHRESH\endcsname{\reviewed{}}
\expandafter\def\csname GW230920_071124_CWBMEETSFARTHRESH\endcsname{\reviewed{}}
\expandafter\def\csname GW230922_020344_CWBMEETSFARTHRESH\endcsname{\reviewed{}}
\expandafter\def\csname GW230922_040658_CWBMEETSFARTHRESH\endcsname{\reviewed{}}
\expandafter\def\csname GW230924_124453_CWBMEETSFARTHRESH\endcsname{\reviewed{}}
\expandafter\def\csname GW230925_143957_CWBMEETSFARTHRESH\endcsname{\reviewed{\it }}
\expandafter\def\csname GW230927_043729_CWBMEETSFARTHRESH\endcsname{\reviewed{}}
\expandafter\def\csname GW230927_153832_CWBMEETSFARTHRESH\endcsname{\reviewed{}}
\expandafter\def\csname GW230928_215827_CWBMEETSFARTHRESH\endcsname{\reviewed{}}
\expandafter\def\csname GW230930_110730_CWBMEETSFARTHRESH\endcsname{\reviewed{\it }}
\expandafter\def\csname GW231001_140220_CWBMEETSFARTHRESH\endcsname{\reviewed{}}
\expandafter\def\csname GW231002_143916_CWBMEETSFARTHRESH\endcsname{\reviewed{}}
\expandafter\def\csname GW231004_232346_CWBMEETSFARTHRESH\endcsname{\reviewed{}}
\expandafter\def\csname GW231005_021030_CWBMEETSFARTHRESH\endcsname{\reviewed{}}
\expandafter\def\csname GW231005_091549_CWBMEETSFARTHRESH\endcsname{\reviewed{\it }}
\expandafter\def\csname GW231005_144455_CWBMEETSFARTHRESH\endcsname{\reviewed{}}
\expandafter\def\csname GW231007_134720_CWBMEETSFARTHRESH\endcsname{\reviewed{}}
\expandafter\def\csname GW231008_142521_CWBMEETSFARTHRESH\endcsname{\reviewed{}}
\expandafter\def\csname GW231013_135504_CWBMEETSFARTHRESH\endcsname{\reviewed{}}
\expandafter\def\csname GW231014_040532_CWBMEETSFARTHRESH\endcsname{\reviewed{\it }}
\expandafter\def\csname GW231018_233037_CWBMEETSFARTHRESH\endcsname{\reviewed{}}
\expandafter\def\csname GW231020_142947_CWBMEETSFARTHRESH\endcsname{\reviewed{}}
\expandafter\def\csname GW231024_023603_CWBMEETSFARTHRESH\endcsname{\reviewed{}}
\expandafter\def\csname GW231025_142306_CWBMEETSFARTHRESH\endcsname{\reviewed{\it }}
\expandafter\def\csname GW231026_130704_CWBMEETSFARTHRESH\endcsname{\reviewed{}}
\expandafter\def\csname GW231028_153006_CWBMEETSFARTHRESH\endcsname{\reviewed{}}
\expandafter\def\csname GW231029_111508_CWBMEETSFARTHRESH\endcsname{\reviewed{}}
\expandafter\def\csname GW231102_052214_CWBMEETSFARTHRESH\endcsname{\reviewed{\it }}
\expandafter\def\csname GW231102_071736_CWBMEETSFARTHRESH\endcsname{\reviewed{}}
\expandafter\def\csname GW231102_232433_CWBMEETSFARTHRESH\endcsname{\reviewed{}}
\expandafter\def\csname GW231104_133418_CWBMEETSFARTHRESH\endcsname{\reviewed{}}
\expandafter\def\csname GW231108_125142_CWBMEETSFARTHRESH\endcsname{\reviewed{}}
\expandafter\def\csname GW231110_040320_CWBMEETSFARTHRESH\endcsname{\reviewed{}}
\expandafter\def\csname GW231113_062050_CWBMEETSFARTHRESH\endcsname{\reviewed{}}
\expandafter\def\csname GW231113_112825_CWBMEETSFARTHRESH\endcsname{\reviewed{}}
\expandafter\def\csname GW231113_122623_CWBMEETSFARTHRESH\endcsname{\reviewed{}}
\expandafter\def\csname GW231113_150041_CWBMEETSFARTHRESH\endcsname{\reviewed{\it }}
\expandafter\def\csname GW231113_200417_CWBMEETSFARTHRESH\endcsname{\reviewed{}}
\expandafter\def\csname GW231114_043211_CWBMEETSFARTHRESH\endcsname{\reviewed{}}
\expandafter\def\csname GW231118_005626_CWBMEETSFARTHRESH\endcsname{\reviewed{}}
\expandafter\def\csname GW231118_071402_CWBMEETSFARTHRESH\endcsname{\reviewed{}}
\expandafter\def\csname GW231118_090602_CWBMEETSFARTHRESH\endcsname{\reviewed{}}
\expandafter\def\csname GW231119_075248_CWBMEETSFARTHRESH\endcsname{\reviewed{\it }}
\expandafter\def\csname GW231120_022103_CWBMEETSFARTHRESH\endcsname{\reviewed{}}
\expandafter\def\csname GW231123_135430_CWBMEETSFARTHRESH\endcsname{\reviewed{}}
\expandafter\def\csname GW231126_010928_CWBMEETSFARTHRESH\endcsname{\reviewed{\it }}
\expandafter\def\csname GW231127_061546_CWBMEETSFARTHRESH\endcsname{\reviewed{}}
\expandafter\def\csname GW231127_165300_CWBMEETSFARTHRESH\endcsname{\reviewed{}}
\expandafter\def\csname GW231129_081745_CWBMEETSFARTHRESH\endcsname{\reviewed{}}
\expandafter\def\csname GW231204_090648_CWBMEETSFARTHRESH\endcsname{\reviewed{}}
\expandafter\def\csname GW231206_010629_CWBMEETSFARTHRESH\endcsname{\reviewed{\it }}
\expandafter\def\csname GW231206_233134_CWBMEETSFARTHRESH\endcsname{\reviewed{}}
\expandafter\def\csname GW231206_233901_CWBMEETSFARTHRESH\endcsname{\reviewed{}}
\expandafter\def\csname GW231213_111417_CWBMEETSFARTHRESH\endcsname{\reviewed{}}
\expandafter\def\csname GW231220_173406_CWBMEETSFARTHRESH\endcsname{\reviewed{\it }}
\expandafter\def\csname GW231221_135041_CWBMEETSFARTHRESH\endcsname{\reviewed{}}
\expandafter\def\csname GW231223_032836_CWBMEETSFARTHRESH\endcsname{\reviewed{}}
\expandafter\def\csname GW231223_075055_CWBMEETSFARTHRESH\endcsname{\reviewed{}}
\expandafter\def\csname GW231223_202619_CWBMEETSFARTHRESH\endcsname{\reviewed{}}
\expandafter\def\csname GW231224_024321_CWBMEETSFARTHRESH\endcsname{\reviewed{}}
\expandafter\def\csname GW231226_101520_CWBMEETSFARTHRESH\endcsname{\reviewed{}}
\expandafter\def\csname GW231230_170116_CWBMEETSFARTHRESH\endcsname{\reviewed{}}
\expandafter\def\csname GW231231_120147_CWBMEETSFARTHRESH\endcsname{\reviewed{\it }}
\expandafter\def\csname GW231231_154016_CWBMEETSFARTHRESH\endcsname{\reviewed{}}
\expandafter\def\csname GW240104_164932_CWBMEETSFARTHRESH\endcsname{\reviewed{}}
\expandafter\def\csname GW240105_151143_CWBMEETSFARTHRESH\endcsname{\reviewed{}}
\expandafter\def\csname GW240107_013215_CWBMEETSFARTHRESH\endcsname{\reviewed{}}
\expandafter\def\csname GW240109_050431_CWBMEETSFARTHRESH\endcsname{\reviewed{}}

\expandafter\def\csname GW230517_044807_GSTLALFAR\endcsname{\reviewed{\ensuremath{8.5}}}
\expandafter\def\csname GW230518_125908_GSTLALFAR\endcsname{\reviewed{\ensuremath{< \ensuremath{1.0 \times 10^{-5}}}}}
\expandafter\def\csname GW230528_145129_GSTLALFAR\endcsname{\reviewed{\ensuremath{14}}}
\expandafter\def\csname GW230529_181500_GSTLALFAR\endcsname{\reviewed{\ensuremath{0.0056}}}
\expandafter\def\csname GW230531_141100_GSTLALFAR\endcsname{\reviewed{\text{--}}}
\expandafter\def\csname GW230601_224134_GSTLALFAR\endcsname{\reviewed{\ensuremath{< \ensuremath{1.0 \times 10^{-5}}}}}
\expandafter\def\csname GW230603_174756_GSTLALFAR\endcsname{\reviewed{\text{--}}}
\expandafter\def\csname GW230605_065343_GSTLALFAR\endcsname{\reviewed{\ensuremath{2.3 \times 10^{-5}}}}
\expandafter\def\csname GW230606_004305_GSTLALFAR\endcsname{\reviewed{\ensuremath{0.0013}}}
\expandafter\def\csname GW230606_024545_GSTLALFAR\endcsname{\reviewed{\ensuremath{450}}}
\expandafter\def\csname GW230606_065320_GSTLALFAR\endcsname{\reviewed{\ensuremath{7.9}}}
\expandafter\def\csname GW230608_205047_GSTLALFAR\endcsname{\reviewed{\ensuremath{0.0011}}}
\expandafter\def\csname GW230609_010824_GSTLALFAR\endcsname{\reviewed{\ensuremath{2.7}}}
\expandafter\def\csname GW230609_064958_GSTLALFAR\endcsname{\reviewed{\ensuremath{1.3 \times 10^{-4}}}}
\expandafter\def\csname GW230610_061439_GSTLALFAR\endcsname{\reviewed{\ensuremath{13}}}
\expandafter\def\csname GW230615_160825_GSTLALFAR\endcsname{\reviewed{\ensuremath{4.1}}}
\expandafter\def\csname GW230618_102550_GSTLALFAR\endcsname{\reviewed{\ensuremath{190}}}
\expandafter\def\csname GW230624_113103_GSTLALFAR\endcsname{\reviewed{\ensuremath{1.7 \times 10^{-4}}}}
\expandafter\def\csname GW230624_214944_GSTLALFAR\endcsname{\reviewed{\ensuremath{590}}}
\expandafter\def\csname GW230625_211655_GSTLALFAR\endcsname{\reviewed{\ensuremath{44}}}
\expandafter\def\csname GW230627_015337_GSTLALFAR\endcsname{\reviewed{\ensuremath{< \ensuremath{1.0 \times 10^{-5}}}}}
\expandafter\def\csname GW230628_231200_GSTLALFAR\endcsname{\reviewed{\ensuremath{< \ensuremath{1.0 \times 10^{-5}}}}}
\expandafter\def\csname GW230630_070659_GSTLALFAR\endcsname{\reviewed{\ensuremath{0.47}}}
\expandafter\def\csname GW230630_125806_GSTLALFAR\endcsname{\reviewed{\ensuremath{0.24}}}
\expandafter\def\csname GW230630_234532_GSTLALFAR\endcsname{\reviewed{\ensuremath{0.029}}}
\expandafter\def\csname GW230702_162025_GSTLALFAR\endcsname{\reviewed{\ensuremath{670}}}
\expandafter\def\csname GW230702_185453_GSTLALFAR\endcsname{\reviewed{\ensuremath{< \ensuremath{1.0 \times 10^{-5}}}}}
\expandafter\def\csname GW230704_021211_GSTLALFAR\endcsname{\reviewed{\ensuremath{0.20}}}
\expandafter\def\csname GW230704_212616_GSTLALFAR\endcsname{\reviewed{\ensuremath{10}}}
\expandafter\def\csname GW230706_104333_GSTLALFAR\endcsname{\reviewed{\ensuremath{0.22}}}
\expandafter\def\csname GW230707_124047_GSTLALFAR\endcsname{\reviewed{\ensuremath{0.0026}}}
\expandafter\def\csname GW230708_053705_GSTLALFAR\endcsname{\reviewed{\ensuremath{2.4}}}
\expandafter\def\csname GW230708_071859_GSTLALFAR\endcsname{\reviewed{\ensuremath{1.4}}}
\expandafter\def\csname GW230708_230935_GSTLALFAR\endcsname{\reviewed{\ensuremath{0.0036}}}
\expandafter\def\csname GW230709_063445_GSTLALFAR\endcsname{\reviewed{\ensuremath{42}}}
\expandafter\def\csname GW230709_122727_GSTLALFAR\endcsname{\reviewed{\ensuremath{0.16}}}
\expandafter\def\csname GW230712_090405_GSTLALFAR\endcsname{\reviewed{\ensuremath{98}}}
\expandafter\def\csname GW230717_102139_GSTLALFAR\endcsname{\reviewed{\ensuremath{130}}}
\expandafter\def\csname GW230721_222634_GSTLALFAR\endcsname{\reviewed{\text{--}}}
\expandafter\def\csname GW230723_084820_GSTLALFAR\endcsname{\reviewed{\text{--}}}
\expandafter\def\csname GW230723_101834_GSTLALFAR\endcsname{\reviewed{\ensuremath{0.0052}}}
\expandafter\def\csname GW230726_002940_GSTLALFAR\endcsname{\reviewed{\ensuremath{< \ensuremath{1.0 \times 10^{-5}}}}}
\expandafter\def\csname GW230728_083628_GSTLALFAR\endcsname{\reviewed{\ensuremath{1.4}}}
\expandafter\def\csname GW230729_082317_GSTLALFAR\endcsname{\reviewed{\ensuremath{0.17}}}
\expandafter\def\csname GW230731_215307_GSTLALFAR\endcsname{\reviewed{\ensuremath{< \ensuremath{1.0 \times 10^{-5}}}}}
\expandafter\def\csname GW230803_033412_GSTLALFAR\endcsname{\reviewed{\ensuremath{2.9}}}
\expandafter\def\csname GW230805_034249_GSTLALFAR\endcsname{\reviewed{\ensuremath{0.0063}}}
\expandafter\def\csname GW230806_204041_GSTLALFAR\endcsname{\reviewed{\ensuremath{0.0035}}}
\expandafter\def\csname GW230807_205045_GSTLALFAR\endcsname{\reviewed{\ensuremath{2.9}}}
\expandafter\def\csname GW230811_032116_GSTLALFAR\endcsname{\reviewed{\ensuremath{< \ensuremath{1.0 \times 10^{-5}}}}}
\expandafter\def\csname GW230814_061920_GSTLALFAR\endcsname{\reviewed{\ensuremath{5.9 \times 10^{-4}}}}
\expandafter\def\csname GW230814_230901_GSTLALFAR\endcsname{\reviewed{\ensuremath{< \ensuremath{1.0 \times 10^{-5}}}}}
\expandafter\def\csname GW230817_212349_GSTLALFAR\endcsname{\reviewed{\ensuremath{130}}}
\expandafter\def\csname GW230819_171910_GSTLALFAR\endcsname{\reviewed{\ensuremath{0.013}}}
\expandafter\def\csname GW230820_212515_GSTLALFAR\endcsname{\reviewed{\ensuremath{0.24}}}
\expandafter\def\csname GW230822_230337_GSTLALFAR\endcsname{\reviewed{\ensuremath{1.4}}}
\expandafter\def\csname GW230823_142524_GSTLALFAR\endcsname{\reviewed{\text{--}}}
\expandafter\def\csname GW230824_033047_GSTLALFAR\endcsname{\reviewed{\ensuremath{< \ensuremath{1.0 \times 10^{-5}}}}}
\expandafter\def\csname GW230824_135331_GSTLALFAR\endcsname{\reviewed{\text{--}}}
\expandafter\def\csname GW230825_041334_GSTLALFAR\endcsname{\reviewed{\ensuremath{0.093}}}
\expandafter\def\csname GW230830_064744_GSTLALFAR\endcsname{\reviewed{\ensuremath{3.2}}}
\expandafter\def\csname GW230831_015414_GSTLALFAR\endcsname{\reviewed{\ensuremath{0.61}}}
\expandafter\def\csname GW230831_134621_GSTLALFAR\endcsname{\reviewed{\ensuremath{43}}}
\expandafter\def\csname GW230902_122814_GSTLALFAR\endcsname{\reviewed{\text{--}}}
\expandafter\def\csname GW230902_150325_GSTLALFAR\endcsname{\reviewed{\ensuremath{7.4}}}
\expandafter\def\csname GW230902_172430_GSTLALFAR\endcsname{\reviewed{\ensuremath{270}}}
\expandafter\def\csname GW230902_224555_GSTLALFAR\endcsname{\reviewed{\ensuremath{82}}}
\expandafter\def\csname GW230904_051013_GSTLALFAR\endcsname{\reviewed{\ensuremath{3.7 \times 10^{-5}}}}
\expandafter\def\csname GW230904_152545_GSTLALFAR\endcsname{\reviewed{\text{--}}}
\expandafter\def\csname GW230911_195324_GSTLALFAR\endcsname{\reviewed{\ensuremath{0.014}}}
\expandafter\def\csname GW230914_111401_GSTLALFAR\endcsname{\reviewed{\ensuremath{< \ensuremath{1.0 \times 10^{-5}}}}}
\expandafter\def\csname GW230919_215712_GSTLALFAR\endcsname{\reviewed{\ensuremath{< \ensuremath{1.0 \times 10^{-5}}}}}
\expandafter\def\csname GW230920_064709_GSTLALFAR\endcsname{\reviewed{\ensuremath{490}}}
\expandafter\def\csname GW230920_071124_GSTLALFAR\endcsname{\reviewed{\ensuremath{< \ensuremath{1.0 \times 10^{-5}}}}}
\expandafter\def\csname GW230922_020344_GSTLALFAR\endcsname{\reviewed{\ensuremath{< \ensuremath{1.0 \times 10^{-5}}}}}
\expandafter\def\csname GW230922_040658_GSTLALFAR\endcsname{\reviewed{\ensuremath{< \ensuremath{1.0 \times 10^{-5}}}}}
\expandafter\def\csname GW230924_124453_GSTLALFAR\endcsname{\reviewed{\ensuremath{< \ensuremath{1.0 \times 10^{-5}}}}}
\expandafter\def\csname GW230925_143957_GSTLALFAR\endcsname{\reviewed{\text{--}}}
\expandafter\def\csname GW230927_043729_GSTLALFAR\endcsname{\reviewed{\ensuremath{< \ensuremath{1.0 \times 10^{-5}}}}}
\expandafter\def\csname GW230927_153832_GSTLALFAR\endcsname{\reviewed{\ensuremath{< \ensuremath{1.0 \times 10^{-5}}}}}
\expandafter\def\csname GW230928_215827_GSTLALFAR\endcsname{\reviewed{\ensuremath{1.4 \times 10^{-5}}}}
\expandafter\def\csname GW230930_110730_GSTLALFAR\endcsname{\reviewed{\ensuremath{0.17}}}
\expandafter\def\csname GW231001_140220_GSTLALFAR\endcsname{\reviewed{\ensuremath{1.5 \times 10^{-5}}}}
\expandafter\def\csname GW231002_143916_GSTLALFAR\endcsname{\reviewed{\ensuremath{79}}}
\expandafter\def\csname GW231004_232346_GSTLALFAR\endcsname{\reviewed{\ensuremath{6.4}}}
\expandafter\def\csname GW231005_021030_GSTLALFAR\endcsname{\reviewed{\ensuremath{0.16}}}
\expandafter\def\csname GW231005_091549_GSTLALFAR\endcsname{\reviewed{\ensuremath{0.040}}}
\expandafter\def\csname GW231005_144455_GSTLALFAR\endcsname{\reviewed{\text{--}}}
\expandafter\def\csname GW231007_134720_GSTLALFAR\endcsname{\reviewed{\ensuremath{8.3}}}
\expandafter\def\csname GW231008_142521_GSTLALFAR\endcsname{\reviewed{\ensuremath{0.0015}}}
\expandafter\def\csname GW231013_135504_GSTLALFAR\endcsname{\reviewed{\text{--}}}
\expandafter\def\csname GW231014_040532_GSTLALFAR\endcsname{\reviewed{\ensuremath{0.21}}}
\expandafter\def\csname GW231018_233037_GSTLALFAR\endcsname{\reviewed{\ensuremath{130}}}
\expandafter\def\csname GW231020_142947_GSTLALFAR\endcsname{\reviewed{\ensuremath{< \ensuremath{1.0 \times 10^{-5}}}}}
\expandafter\def\csname GW231024_023603_GSTLALFAR\endcsname{\reviewed{\ensuremath{14}}}
\expandafter\def\csname GW231025_142306_GSTLALFAR\endcsname{\reviewed{\ensuremath{5.3}}}
\expandafter\def\csname GW231026_130704_GSTLALFAR\endcsname{\reviewed{\ensuremath{1.6}}}
\expandafter\def\csname GW231028_153006_GSTLALFAR\endcsname{\reviewed{\ensuremath{< \ensuremath{1.0 \times 10^{-5}}}}}
\expandafter\def\csname GW231029_111508_GSTLALFAR\endcsname{\reviewed{\ensuremath{5.1 \times 10^{-5}}}}
\expandafter\def\csname GW231102_052214_GSTLALFAR\endcsname{\reviewed{\text{--}}}
\expandafter\def\csname GW231102_071736_GSTLALFAR\endcsname{\reviewed{\ensuremath{< \ensuremath{1.0 \times 10^{-5}}}}}
\expandafter\def\csname GW231102_232433_GSTLALFAR\endcsname{\reviewed{\text{--}}}
\expandafter\def\csname GW231104_133418_GSTLALFAR\endcsname{\reviewed{\ensuremath{< \ensuremath{1.0 \times 10^{-5}}}}}
\expandafter\def\csname GW231108_125142_GSTLALFAR\endcsname{\reviewed{\ensuremath{< \ensuremath{1.0 \times 10^{-5}}}}}
\expandafter\def\csname GW231110_040320_GSTLALFAR\endcsname{\reviewed{\ensuremath{< \ensuremath{1.0 \times 10^{-5}}}}}
\expandafter\def\csname GW231113_062050_GSTLALFAR\endcsname{\reviewed{\ensuremath{5.4}}}
\expandafter\def\csname GW231113_112825_GSTLALFAR\endcsname{\reviewed{\ensuremath{14}}}
\expandafter\def\csname GW231113_122623_GSTLALFAR\endcsname{\reviewed{\ensuremath{0.73}}}
\expandafter\def\csname GW231113_150041_GSTLALFAR\endcsname{\reviewed{\ensuremath{4.5}}}
\expandafter\def\csname GW231113_200417_GSTLALFAR\endcsname{\reviewed{\ensuremath{7.4 \times 10^{-4}}}}
\expandafter\def\csname GW231114_043211_GSTLALFAR\endcsname{\reviewed{\ensuremath{1.2 \times 10^{-4}}}}
\expandafter\def\csname GW231118_005626_GSTLALFAR\endcsname{\reviewed{\ensuremath{1.1 \times 10^{-5}}}}
\expandafter\def\csname GW231118_071402_GSTLALFAR\endcsname{\reviewed{\ensuremath{0.0046}}}
\expandafter\def\csname GW231118_090602_GSTLALFAR\endcsname{\reviewed{\ensuremath{< \ensuremath{1.0 \times 10^{-5}}}}}
\expandafter\def\csname GW231119_075248_GSTLALFAR\endcsname{\reviewed{\ensuremath{0.50}}}
\expandafter\def\csname GW231120_022103_GSTLALFAR\endcsname{\reviewed{\ensuremath{3.7}}}
\expandafter\def\csname GW231123_135430_GSTLALFAR\endcsname{\reviewed{\ensuremath{< \ensuremath{1.0 \times 10^{-5}}}}}
\expandafter\def\csname GW231126_010928_GSTLALFAR\endcsname{\reviewed{\ensuremath{8.6}}}
\expandafter\def\csname GW231127_061546_GSTLALFAR\endcsname{\reviewed{\ensuremath{11}}}
\expandafter\def\csname GW231127_165300_GSTLALFAR\endcsname{\reviewed{\ensuremath{0.030}}}
\expandafter\def\csname GW231129_081745_GSTLALFAR\endcsname{\reviewed{\ensuremath{0.22}}}
\expandafter\def\csname GW231204_090648_GSTLALFAR\endcsname{\reviewed{\ensuremath{3.5}}}
\expandafter\def\csname GW231206_010629_GSTLALFAR\endcsname{\reviewed{\ensuremath{61}}}
\expandafter\def\csname GW231206_233134_GSTLALFAR\endcsname{\reviewed{\ensuremath{< \ensuremath{1.0 \times 10^{-5}}}}}
\expandafter\def\csname GW231206_233901_GSTLALFAR\endcsname{\reviewed{\ensuremath{< \ensuremath{1.0 \times 10^{-5}}}}}
\expandafter\def\csname GW231213_111417_GSTLALFAR\endcsname{\reviewed{\ensuremath{< \ensuremath{1.0 \times 10^{-5}}}}}
\expandafter\def\csname GW231220_173406_GSTLALFAR\endcsname{\reviewed{\ensuremath{36}}}
\expandafter\def\csname GW231221_135041_GSTLALFAR\endcsname{\reviewed{\ensuremath{8.5}}}
\expandafter\def\csname GW231223_032836_GSTLALFAR\endcsname{\reviewed{\ensuremath{3.6 \times 10^{-4}}}}
\expandafter\def\csname GW231223_075055_GSTLALFAR\endcsname{\reviewed{\ensuremath{9.4}}}
\expandafter\def\csname GW231223_202619_GSTLALFAR\endcsname{\reviewed{\ensuremath{3.2}}}
\expandafter\def\csname GW231224_024321_GSTLALFAR\endcsname{\reviewed{\ensuremath{< \ensuremath{1.0 \times 10^{-5}}}}}
\expandafter\def\csname GW231226_101520_GSTLALFAR\endcsname{\reviewed{\ensuremath{< \ensuremath{1.0 \times 10^{-5}}}}}
\expandafter\def\csname GW231230_170116_GSTLALFAR\endcsname{\reviewed{\ensuremath{72}}}
\expandafter\def\csname GW231231_120147_GSTLALFAR\endcsname{\reviewed{\ensuremath{63}}}
\expandafter\def\csname GW231231_154016_GSTLALFAR\endcsname{\reviewed{\ensuremath{< \ensuremath{1.0 \times 10^{-5}}}}}
\expandafter\def\csname GW240104_164932_GSTLALFAR\endcsname{\reviewed{\ensuremath{< \ensuremath{1.0 \times 10^{-5}}}}}
\expandafter\def\csname GW240105_151143_GSTLALFAR\endcsname{\reviewed{\text{--}}}
\expandafter\def\csname GW240107_013215_GSTLALFAR\endcsname{\reviewed{\ensuremath{0.23}}}
\expandafter\def\csname GW240109_050431_GSTLALFAR\endcsname{\reviewed{\ensuremath{2.2 \times 10^{-4}}}}

\expandafter\def\csname GW230517_044807_GSTLALIFAR\endcsname{\reviewed{\ensuremath{0.12}}}
\expandafter\def\csname GW230518_125908_GSTLALIFAR\endcsname{\reviewed{\ensuremath{1.0 \times 10^{5}}}}
\expandafter\def\csname GW230528_145129_GSTLALIFAR\endcsname{\reviewed{\ensuremath{0.070}}}
\expandafter\def\csname GW230529_181500_GSTLALIFAR\endcsname{\reviewed{\ensuremath{180}}}
\expandafter\def\csname GW230531_141100_GSTLALIFAR\endcsname{\reviewed{\text{--}}}
\expandafter\def\csname GW230601_224134_GSTLALIFAR\endcsname{\reviewed{\ensuremath{1.0 \times 10^{5}}}}
\expandafter\def\csname GW230603_174756_GSTLALIFAR\endcsname{\reviewed{\text{--}}}
\expandafter\def\csname GW230605_065343_GSTLALIFAR\endcsname{\reviewed{\ensuremath{4.4 \times 10^{4}}}}
\expandafter\def\csname GW230606_004305_GSTLALIFAR\endcsname{\reviewed{\ensuremath{790}}}
\expandafter\def\csname GW230606_024545_GSTLALIFAR\endcsname{\reviewed{\ensuremath{0.0022}}}
\expandafter\def\csname GW230606_065320_GSTLALIFAR\endcsname{\reviewed{\ensuremath{0.13}}}
\expandafter\def\csname GW230608_205047_GSTLALIFAR\endcsname{\reviewed{\ensuremath{880}}}
\expandafter\def\csname GW230609_010824_GSTLALIFAR\endcsname{\reviewed{\ensuremath{0.37}}}
\expandafter\def\csname GW230609_064958_GSTLALIFAR\endcsname{\reviewed{\ensuremath{7.7 \times 10^{3}}}}
\expandafter\def\csname GW230610_061439_GSTLALIFAR\endcsname{\reviewed{\ensuremath{0.080}}}
\expandafter\def\csname GW230615_160825_GSTLALIFAR\endcsname{\reviewed{\ensuremath{0.24}}}
\expandafter\def\csname GW230618_102550_GSTLALIFAR\endcsname{\reviewed{\ensuremath{0.0054}}}
\expandafter\def\csname GW230624_113103_GSTLALIFAR\endcsname{\reviewed{\ensuremath{5.9 \times 10^{3}}}}
\expandafter\def\csname GW230624_214944_GSTLALIFAR\endcsname{\reviewed{\ensuremath{0.0017}}}
\expandafter\def\csname GW230625_211655_GSTLALIFAR\endcsname{\reviewed{\ensuremath{0.023}}}
\expandafter\def\csname GW230627_015337_GSTLALIFAR\endcsname{\reviewed{\ensuremath{1.0 \times 10^{5}}}}
\expandafter\def\csname GW230628_231200_GSTLALIFAR\endcsname{\reviewed{\ensuremath{1.0 \times 10^{5}}}}
\expandafter\def\csname GW230630_070659_GSTLALIFAR\endcsname{\reviewed{\ensuremath{2.1}}}
\expandafter\def\csname GW230630_125806_GSTLALIFAR\endcsname{\reviewed{\ensuremath{4.1}}}
\expandafter\def\csname GW230630_234532_GSTLALIFAR\endcsname{\reviewed{\ensuremath{35}}}
\expandafter\def\csname GW230702_162025_GSTLALIFAR\endcsname{\reviewed{\ensuremath{0.0015}}}
\expandafter\def\csname GW230702_185453_GSTLALIFAR\endcsname{\reviewed{\ensuremath{1.0 \times 10^{5}}}}
\expandafter\def\csname GW230704_021211_GSTLALIFAR\endcsname{\reviewed{\ensuremath{5.0}}}
\expandafter\def\csname GW230704_212616_GSTLALIFAR\endcsname{\reviewed{\ensuremath{0.096}}}
\expandafter\def\csname GW230706_104333_GSTLALIFAR\endcsname{\reviewed{\ensuremath{4.5}}}
\expandafter\def\csname GW230707_124047_GSTLALIFAR\endcsname{\reviewed{\ensuremath{390}}}
\expandafter\def\csname GW230708_053705_GSTLALIFAR\endcsname{\reviewed{\ensuremath{0.42}}}
\expandafter\def\csname GW230708_071859_GSTLALIFAR\endcsname{\reviewed{\ensuremath{0.69}}}
\expandafter\def\csname GW230708_230935_GSTLALIFAR\endcsname{\reviewed{\ensuremath{280}}}
\expandafter\def\csname GW230709_063445_GSTLALIFAR\endcsname{\reviewed{\ensuremath{0.024}}}
\expandafter\def\csname GW230709_122727_GSTLALIFAR\endcsname{\reviewed{\ensuremath{6.4}}}
\expandafter\def\csname GW230712_090405_GSTLALIFAR\endcsname{\reviewed{\ensuremath{0.010}}}
\expandafter\def\csname GW230717_102139_GSTLALIFAR\endcsname{\reviewed{\ensuremath{0.0077}}}
\expandafter\def\csname GW230721_222634_GSTLALIFAR\endcsname{\reviewed{\text{--}}}
\expandafter\def\csname GW230723_084820_GSTLALIFAR\endcsname{\reviewed{\text{--}}}
\expandafter\def\csname GW230723_101834_GSTLALIFAR\endcsname{\reviewed{\ensuremath{190}}}
\expandafter\def\csname GW230726_002940_GSTLALIFAR\endcsname{\reviewed{\ensuremath{1.0 \times 10^{5}}}}
\expandafter\def\csname GW230728_083628_GSTLALIFAR\endcsname{\reviewed{\ensuremath{0.70}}}
\expandafter\def\csname GW230729_082317_GSTLALIFAR\endcsname{\reviewed{\ensuremath{5.8}}}
\expandafter\def\csname GW230731_215307_GSTLALIFAR\endcsname{\reviewed{\ensuremath{1.0 \times 10^{5}}}}
\expandafter\def\csname GW230803_033412_GSTLALIFAR\endcsname{\reviewed{\ensuremath{0.35}}}
\expandafter\def\csname GW230805_034249_GSTLALIFAR\endcsname{\reviewed{\ensuremath{160}}}
\expandafter\def\csname GW230806_204041_GSTLALIFAR\endcsname{\reviewed{\ensuremath{280}}}
\expandafter\def\csname GW230807_205045_GSTLALIFAR\endcsname{\reviewed{\ensuremath{0.35}}}
\expandafter\def\csname GW230811_032116_GSTLALIFAR\endcsname{\reviewed{\ensuremath{1.0 \times 10^{5}}}}
\expandafter\def\csname GW230814_061920_GSTLALIFAR\endcsname{\reviewed{\ensuremath{1.7 \times 10^{3}}}}
\expandafter\def\csname GW230814_230901_GSTLALIFAR\endcsname{\reviewed{\ensuremath{1.0 \times 10^{5}}}}
\expandafter\def\csname GW230817_212349_GSTLALIFAR\endcsname{\reviewed{\ensuremath{0.0079}}}
\expandafter\def\csname GW230819_171910_GSTLALIFAR\endcsname{\reviewed{\ensuremath{77}}}
\expandafter\def\csname GW230820_212515_GSTLALIFAR\endcsname{\reviewed{\ensuremath{4.2}}}
\expandafter\def\csname GW230822_230337_GSTLALIFAR\endcsname{\reviewed{\ensuremath{0.69}}}
\expandafter\def\csname GW230823_142524_GSTLALIFAR\endcsname{\reviewed{\text{--}}}
\expandafter\def\csname GW230824_033047_GSTLALIFAR\endcsname{\reviewed{\ensuremath{1.0 \times 10^{5}}}}
\expandafter\def\csname GW230824_135331_GSTLALIFAR\endcsname{\reviewed{\text{--}}}
\expandafter\def\csname GW230825_041334_GSTLALIFAR\endcsname{\reviewed{\ensuremath{11}}}
\expandafter\def\csname GW230830_064744_GSTLALIFAR\endcsname{\reviewed{\ensuremath{0.31}}}
\expandafter\def\csname GW230831_015414_GSTLALIFAR\endcsname{\reviewed{\ensuremath{1.6}}}
\expandafter\def\csname GW230831_134621_GSTLALIFAR\endcsname{\reviewed{\ensuremath{0.023}}}
\expandafter\def\csname GW230902_122814_GSTLALIFAR\endcsname{\reviewed{\text{--}}}
\expandafter\def\csname GW230902_150325_GSTLALIFAR\endcsname{\reviewed{\ensuremath{0.14}}}
\expandafter\def\csname GW230902_172430_GSTLALIFAR\endcsname{\reviewed{\ensuremath{0.0037}}}
\expandafter\def\csname GW230902_224555_GSTLALIFAR\endcsname{\reviewed{\ensuremath{0.012}}}
\expandafter\def\csname GW230904_051013_GSTLALIFAR\endcsname{\reviewed{\ensuremath{2.7 \times 10^{4}}}}
\expandafter\def\csname GW230904_152545_GSTLALIFAR\endcsname{\reviewed{\text{--}}}
\expandafter\def\csname GW230911_195324_GSTLALIFAR\endcsname{\reviewed{\ensuremath{73}}}
\expandafter\def\csname GW230914_111401_GSTLALIFAR\endcsname{\reviewed{\ensuremath{1.0 \times 10^{5}}}}
\expandafter\def\csname GW230919_215712_GSTLALIFAR\endcsname{\reviewed{\ensuremath{1.0 \times 10^{5}}}}
\expandafter\def\csname GW230920_064709_GSTLALIFAR\endcsname{\reviewed{\ensuremath{0.0020}}}
\expandafter\def\csname GW230920_071124_GSTLALIFAR\endcsname{\reviewed{\ensuremath{1.0 \times 10^{5}}}}
\expandafter\def\csname GW230922_020344_GSTLALIFAR\endcsname{\reviewed{\ensuremath{1.0 \times 10^{5}}}}
\expandafter\def\csname GW230922_040658_GSTLALIFAR\endcsname{\reviewed{\ensuremath{1.0 \times 10^{5}}}}
\expandafter\def\csname GW230924_124453_GSTLALIFAR\endcsname{\reviewed{\ensuremath{1.0 \times 10^{5}}}}
\expandafter\def\csname GW230925_143957_GSTLALIFAR\endcsname{\reviewed{\text{--}}}
\expandafter\def\csname GW230927_043729_GSTLALIFAR\endcsname{\reviewed{\ensuremath{1.0 \times 10^{5}}}}
\expandafter\def\csname GW230927_153832_GSTLALIFAR\endcsname{\reviewed{\ensuremath{1.0 \times 10^{5}}}}
\expandafter\def\csname GW230928_215827_GSTLALIFAR\endcsname{\reviewed{\ensuremath{7.2 \times 10^{4}}}}
\expandafter\def\csname GW230930_110730_GSTLALIFAR\endcsname{\reviewed{\ensuremath{5.9}}}
\expandafter\def\csname GW231001_140220_GSTLALIFAR\endcsname{\reviewed{\ensuremath{6.6 \times 10^{4}}}}
\expandafter\def\csname GW231002_143916_GSTLALIFAR\endcsname{\reviewed{\ensuremath{0.013}}}
\expandafter\def\csname GW231004_232346_GSTLALIFAR\endcsname{\reviewed{\ensuremath{0.16}}}
\expandafter\def\csname GW231005_021030_GSTLALIFAR\endcsname{\reviewed{\ensuremath{6.1}}}
\expandafter\def\csname GW231005_091549_GSTLALIFAR\endcsname{\reviewed{\ensuremath{25}}}
\expandafter\def\csname GW231005_144455_GSTLALIFAR\endcsname{\reviewed{\text{--}}}
\expandafter\def\csname GW231007_134720_GSTLALIFAR\endcsname{\reviewed{\ensuremath{0.12}}}
\expandafter\def\csname GW231008_142521_GSTLALIFAR\endcsname{\reviewed{\ensuremath{680}}}
\expandafter\def\csname GW231013_135504_GSTLALIFAR\endcsname{\reviewed{\text{--}}}
\expandafter\def\csname GW231014_040532_GSTLALIFAR\endcsname{\reviewed{\ensuremath{4.8}}}
\expandafter\def\csname GW231018_233037_GSTLALIFAR\endcsname{\reviewed{\ensuremath{0.0077}}}
\expandafter\def\csname GW231020_142947_GSTLALIFAR\endcsname{\reviewed{\ensuremath{1.0 \times 10^{5}}}}
\expandafter\def\csname GW231024_023603_GSTLALIFAR\endcsname{\reviewed{\ensuremath{0.074}}}
\expandafter\def\csname GW231025_142306_GSTLALIFAR\endcsname{\reviewed{\ensuremath{0.19}}}
\expandafter\def\csname GW231026_130704_GSTLALIFAR\endcsname{\reviewed{\ensuremath{0.61}}}
\expandafter\def\csname GW231028_153006_GSTLALIFAR\endcsname{\reviewed{\ensuremath{1.0 \times 10^{5}}}}
\expandafter\def\csname GW231029_111508_GSTLALIFAR\endcsname{\reviewed{\ensuremath{2.0 \times 10^{4}}}}
\expandafter\def\csname GW231102_052214_GSTLALIFAR\endcsname{\reviewed{\text{--}}}
\expandafter\def\csname GW231102_071736_GSTLALIFAR\endcsname{\reviewed{\ensuremath{1.0 \times 10^{5}}}}
\expandafter\def\csname GW231102_232433_GSTLALIFAR\endcsname{\reviewed{\text{--}}}
\expandafter\def\csname GW231104_133418_GSTLALIFAR\endcsname{\reviewed{\ensuremath{1.0 \times 10^{5}}}}
\expandafter\def\csname GW231108_125142_GSTLALIFAR\endcsname{\reviewed{\ensuremath{1.0 \times 10^{5}}}}
\expandafter\def\csname GW231110_040320_GSTLALIFAR\endcsname{\reviewed{\ensuremath{1.0 \times 10^{5}}}}
\expandafter\def\csname GW231113_062050_GSTLALIFAR\endcsname{\reviewed{\ensuremath{0.19}}}
\expandafter\def\csname GW231113_112825_GSTLALIFAR\endcsname{\reviewed{\ensuremath{0.074}}}
\expandafter\def\csname GW231113_122623_GSTLALIFAR\endcsname{\reviewed{\ensuremath{1.4}}}
\expandafter\def\csname GW231113_150041_GSTLALIFAR\endcsname{\reviewed{\ensuremath{0.22}}}
\expandafter\def\csname GW231113_200417_GSTLALIFAR\endcsname{\reviewed{\ensuremath{1.4 \times 10^{3}}}}
\expandafter\def\csname GW231114_043211_GSTLALIFAR\endcsname{\reviewed{\ensuremath{8.2 \times 10^{3}}}}
\expandafter\def\csname GW231118_005626_GSTLALIFAR\endcsname{\reviewed{\ensuremath{8.7 \times 10^{4}}}}
\expandafter\def\csname GW231118_071402_GSTLALIFAR\endcsname{\reviewed{\ensuremath{220}}}
\expandafter\def\csname GW231118_090602_GSTLALIFAR\endcsname{\reviewed{\ensuremath{1.0 \times 10^{5}}}}
\expandafter\def\csname GW231119_075248_GSTLALIFAR\endcsname{\reviewed{\ensuremath{2.0}}}
\expandafter\def\csname GW231120_022103_GSTLALIFAR\endcsname{\reviewed{\ensuremath{0.27}}}
\expandafter\def\csname GW231123_135430_GSTLALIFAR\endcsname{\reviewed{\ensuremath{1.0 \times 10^{5}}}}
\expandafter\def\csname GW231126_010928_GSTLALIFAR\endcsname{\reviewed{\ensuremath{0.12}}}
\expandafter\def\csname GW231127_061546_GSTLALIFAR\endcsname{\reviewed{\ensuremath{0.090}}}
\expandafter\def\csname GW231127_165300_GSTLALIFAR\endcsname{\reviewed{\ensuremath{33}}}
\expandafter\def\csname GW231129_081745_GSTLALIFAR\endcsname{\reviewed{\ensuremath{4.6}}}
\expandafter\def\csname GW231204_090648_GSTLALIFAR\endcsname{\reviewed{\ensuremath{0.28}}}
\expandafter\def\csname GW231206_010629_GSTLALIFAR\endcsname{\reviewed{\ensuremath{0.016}}}
\expandafter\def\csname GW231206_233134_GSTLALIFAR\endcsname{\reviewed{\ensuremath{1.0 \times 10^{5}}}}
\expandafter\def\csname GW231206_233901_GSTLALIFAR\endcsname{\reviewed{\ensuremath{1.0 \times 10^{5}}}}
\expandafter\def\csname GW231213_111417_GSTLALIFAR\endcsname{\reviewed{\ensuremath{1.0 \times 10^{5}}}}
\expandafter\def\csname GW231220_173406_GSTLALIFAR\endcsname{\reviewed{\ensuremath{0.028}}}
\expandafter\def\csname GW231221_135041_GSTLALIFAR\endcsname{\reviewed{\ensuremath{0.12}}}
\expandafter\def\csname GW231223_032836_GSTLALIFAR\endcsname{\reviewed{\ensuremath{2.8 \times 10^{3}}}}
\expandafter\def\csname GW231223_075055_GSTLALIFAR\endcsname{\reviewed{\ensuremath{0.11}}}
\expandafter\def\csname GW231223_202619_GSTLALIFAR\endcsname{\reviewed{\ensuremath{0.31}}}
\expandafter\def\csname GW231224_024321_GSTLALIFAR\endcsname{\reviewed{\ensuremath{1.0 \times 10^{5}}}}
\expandafter\def\csname GW231226_101520_GSTLALIFAR\endcsname{\reviewed{\ensuremath{1.0 \times 10^{5}}}}
\expandafter\def\csname GW231230_170116_GSTLALIFAR\endcsname{\reviewed{\ensuremath{0.014}}}
\expandafter\def\csname GW231231_120147_GSTLALIFAR\endcsname{\reviewed{\ensuremath{0.016}}}
\expandafter\def\csname GW231231_154016_GSTLALIFAR\endcsname{\reviewed{\ensuremath{1.0 \times 10^{5}}}}
\expandafter\def\csname GW240104_164932_GSTLALIFAR\endcsname{\reviewed{\ensuremath{1.0 \times 10^{5}}}}
\expandafter\def\csname GW240105_151143_GSTLALIFAR\endcsname{\reviewed{\text{--}}}
\expandafter\def\csname GW240107_013215_GSTLALIFAR\endcsname{\reviewed{\ensuremath{4.4}}}
\expandafter\def\csname GW240109_050431_GSTLALIFAR\endcsname{\reviewed{\ensuremath{4.6 \times 10^{3}}}}

\expandafter\def\csname GW230517_044807_GSTLALSNR\endcsname{\reviewed{\ensuremath{11.8}}}
\expandafter\def\csname GW230518_125908_GSTLALSNR\endcsname{\reviewed{\ensuremath{13.7}}}
\expandafter\def\csname GW230528_145129_GSTLALSNR\endcsname{\reviewed{\ensuremath{8.8}}}
\expandafter\def\csname GW230529_181500_GSTLALSNR\endcsname{\reviewed{\ensuremath{11.8}}}
\expandafter\def\csname GW230531_141100_GSTLALSNR\endcsname{\reviewed{\text{--}}}
\expandafter\def\csname GW230601_224134_GSTLALSNR\endcsname{\reviewed{\ensuremath{11.8}}}
\expandafter\def\csname GW230603_174756_GSTLALSNR\endcsname{\reviewed{\text{--}}}
\expandafter\def\csname GW230605_065343_GSTLALSNR\endcsname{\reviewed{\ensuremath{10.7}}}
\expandafter\def\csname GW230606_004305_GSTLALSNR\endcsname{\reviewed{\ensuremath{10.9}}}
\expandafter\def\csname GW230606_024545_GSTLALSNR\endcsname{\reviewed{\ensuremath{7.4}}}
\expandafter\def\csname GW230606_065320_GSTLALSNR\endcsname{\reviewed{\ensuremath{12.6}}}
\expandafter\def\csname GW230608_205047_GSTLALSNR\endcsname{\reviewed{\ensuremath{10.2}}}
\expandafter\def\csname GW230609_010824_GSTLALSNR\endcsname{\reviewed{\ensuremath{7.9}}}
\expandafter\def\csname GW230609_064958_GSTLALSNR\endcsname{\reviewed{\ensuremath{10.0}}}
\expandafter\def\csname GW230610_061439_GSTLALSNR\endcsname{\reviewed{\ensuremath{8.3}}}
\expandafter\def\csname GW230615_160825_GSTLALSNR\endcsname{\reviewed{\ensuremath{8.3}}}
\expandafter\def\csname GW230618_102550_GSTLALSNR\endcsname{\reviewed{\ensuremath{7.8}}}
\expandafter\def\csname GW230624_113103_GSTLALSNR\endcsname{\reviewed{\ensuremath{10.0}}}
\expandafter\def\csname GW230624_214944_GSTLALSNR\endcsname{\reviewed{\ensuremath{10.1}}}
\expandafter\def\csname GW230625_211655_GSTLALSNR\endcsname{\reviewed{\ensuremath{7.9}}}
\expandafter\def\csname GW230627_015337_GSTLALSNR\endcsname{\reviewed{\ensuremath{28.3}}}
\expandafter\def\csname GW230628_231200_GSTLALSNR\endcsname{\reviewed{\ensuremath{15.3}}}
\expandafter\def\csname GW230630_070659_GSTLALSNR\endcsname{\reviewed{\ensuremath{9.8}}}
\expandafter\def\csname GW230630_125806_GSTLALSNR\endcsname{\reviewed{\ensuremath{8.1}}}
\expandafter\def\csname GW230630_234532_GSTLALSNR\endcsname{\reviewed{\ensuremath{9.8}}}
\expandafter\def\csname GW230702_162025_GSTLALSNR\endcsname{\reviewed{\ensuremath{8.5}}}
\expandafter\def\csname GW230702_185453_GSTLALSNR\endcsname{\reviewed{\ensuremath{9.8}}}
\expandafter\def\csname GW230704_021211_GSTLALSNR\endcsname{\reviewed{\ensuremath{9.4}}}
\expandafter\def\csname GW230704_212616_GSTLALSNR\endcsname{\reviewed{\ensuremath{8.3}}}
\expandafter\def\csname GW230706_104333_GSTLALSNR\endcsname{\reviewed{\ensuremath{9.2}}}
\expandafter\def\csname GW230707_124047_GSTLALSNR\endcsname{\reviewed{\ensuremath{10.1}}}
\expandafter\def\csname GW230708_053705_GSTLALSNR\endcsname{\reviewed{\ensuremath{8.6}}}
\expandafter\def\csname GW230708_071859_GSTLALSNR\endcsname{\reviewed{\ensuremath{8.1}}}
\expandafter\def\csname GW230708_230935_GSTLALSNR\endcsname{\reviewed{\ensuremath{9.6}}}
\expandafter\def\csname GW230709_063445_GSTLALSNR\endcsname{\reviewed{\ensuremath{7.3}}}
\expandafter\def\csname GW230709_122727_GSTLALSNR\endcsname{\reviewed{\ensuremath{9.9}}}
\expandafter\def\csname GW230712_090405_GSTLALSNR\endcsname{\reviewed{\ensuremath{8.2}}}
\expandafter\def\csname GW230717_102139_GSTLALSNR\endcsname{\reviewed{\ensuremath{7.8}}}
\expandafter\def\csname GW230721_222634_GSTLALSNR\endcsname{\reviewed{\text{--}}}
\expandafter\def\csname GW230723_084820_GSTLALSNR\endcsname{\reviewed{\text{--}}}
\expandafter\def\csname GW230723_101834_GSTLALSNR\endcsname{\reviewed{\ensuremath{9.9}}}
\expandafter\def\csname GW230726_002940_GSTLALSNR\endcsname{\reviewed{\ensuremath{10.5}}}
\expandafter\def\csname GW230728_083628_GSTLALSNR\endcsname{\reviewed{\ensuremath{13.1}}}
\expandafter\def\csname GW230729_082317_GSTLALSNR\endcsname{\reviewed{\ensuremath{9.5}}}
\expandafter\def\csname GW230731_215307_GSTLALSNR\endcsname{\reviewed{\ensuremath{12.2}}}
\expandafter\def\csname GW230803_033412_GSTLALSNR\endcsname{\reviewed{\ensuremath{8.0}}}
\expandafter\def\csname GW230805_034249_GSTLALSNR\endcsname{\reviewed{\ensuremath{9.3}}}
\expandafter\def\csname GW230806_204041_GSTLALSNR\endcsname{\reviewed{\ensuremath{9.1}}}
\expandafter\def\csname GW230807_205045_GSTLALSNR\endcsname{\reviewed{\ensuremath{8.1}}}
\expandafter\def\csname GW230811_032116_GSTLALSNR\endcsname{\reviewed{\ensuremath{12.9}}}
\expandafter\def\csname GW230814_061920_GSTLALSNR\endcsname{\reviewed{\ensuremath{10.2}}}
\expandafter\def\csname GW230814_230901_GSTLALSNR\endcsname{\reviewed{\ensuremath{42.3}}}
\expandafter\def\csname GW230817_212349_GSTLALSNR\endcsname{\reviewed{\ensuremath{7.6}}}
\expandafter\def\csname GW230819_171910_GSTLALSNR\endcsname{\reviewed{\ensuremath{9.0}}}
\expandafter\def\csname GW230820_212515_GSTLALSNR\endcsname{\reviewed{\ensuremath{9.1}}}
\expandafter\def\csname GW230822_230337_GSTLALSNR\endcsname{\reviewed{\ensuremath{8.2}}}
\expandafter\def\csname GW230823_142524_GSTLALSNR\endcsname{\reviewed{\text{--}}}
\expandafter\def\csname GW230824_033047_GSTLALSNR\endcsname{\reviewed{\ensuremath{10.5}}}
\expandafter\def\csname GW230824_135331_GSTLALSNR\endcsname{\reviewed{\text{--}}}
\expandafter\def\csname GW230825_041334_GSTLALSNR\endcsname{\reviewed{\ensuremath{8.7}}}
\expandafter\def\csname GW230830_064744_GSTLALSNR\endcsname{\reviewed{\ensuremath{8.5}}}
\expandafter\def\csname GW230831_015414_GSTLALSNR\endcsname{\reviewed{\ensuremath{8.6}}}
\expandafter\def\csname GW230831_134621_GSTLALSNR\endcsname{\reviewed{\ensuremath{8.8}}}
\expandafter\def\csname GW230902_122814_GSTLALSNR\endcsname{\reviewed{\text{--}}}
\expandafter\def\csname GW230902_150325_GSTLALSNR\endcsname{\reviewed{\ensuremath{7.8}}}
\expandafter\def\csname GW230902_172430_GSTLALSNR\endcsname{\reviewed{\ensuremath{8.4}}}
\expandafter\def\csname GW230902_224555_GSTLALSNR\endcsname{\reviewed{\ensuremath{7.4}}}
\expandafter\def\csname GW230904_051013_GSTLALSNR\endcsname{\reviewed{\ensuremath{10.5}}}
\expandafter\def\csname GW230904_152545_GSTLALSNR\endcsname{\reviewed{\text{--}}}
\expandafter\def\csname GW230911_195324_GSTLALSNR\endcsname{\reviewed{\ensuremath{10.7}}}
\expandafter\def\csname GW230914_111401_GSTLALSNR\endcsname{\reviewed{\ensuremath{15.9}}}
\expandafter\def\csname GW230919_215712_GSTLALSNR\endcsname{\reviewed{\ensuremath{16.3}}}
\expandafter\def\csname GW230920_064709_GSTLALSNR\endcsname{\reviewed{\ensuremath{9.5}}}
\expandafter\def\csname GW230920_071124_GSTLALSNR\endcsname{\reviewed{\ensuremath{10.1}}}
\expandafter\def\csname GW230922_020344_GSTLALSNR\endcsname{\reviewed{\ensuremath{12.3}}}
\expandafter\def\csname GW230922_040658_GSTLALSNR\endcsname{\reviewed{\ensuremath{11.6}}}
\expandafter\def\csname GW230924_124453_GSTLALSNR\endcsname{\reviewed{\ensuremath{13.3}}}
\expandafter\def\csname GW230925_143957_GSTLALSNR\endcsname{\reviewed{\text{--}}}
\expandafter\def\csname GW230927_043729_GSTLALSNR\endcsname{\reviewed{\ensuremath{11.3}}}
\expandafter\def\csname GW230927_153832_GSTLALSNR\endcsname{\reviewed{\ensuremath{19.8}}}
\expandafter\def\csname GW230928_215827_GSTLALSNR\endcsname{\reviewed{\ensuremath{9.5}}}
\expandafter\def\csname GW230930_110730_GSTLALSNR\endcsname{\reviewed{\ensuremath{8.5}}}
\expandafter\def\csname GW231001_140220_GSTLALSNR\endcsname{\reviewed{\ensuremath{10.3}}}
\expandafter\def\csname GW231002_143916_GSTLALSNR\endcsname{\reviewed{\ensuremath{8.8}}}
\expandafter\def\csname GW231004_232346_GSTLALSNR\endcsname{\reviewed{\ensuremath{7.9}}}
\expandafter\def\csname GW231005_021030_GSTLALSNR\endcsname{\reviewed{\ensuremath{9.3}}}
\expandafter\def\csname GW231005_091549_GSTLALSNR\endcsname{\reviewed{\ensuremath{8.9}}}
\expandafter\def\csname GW231005_144455_GSTLALSNR\endcsname{\reviewed{\text{--}}}
\expandafter\def\csname GW231007_134720_GSTLALSNR\endcsname{\reviewed{\ensuremath{8.1}}}
\expandafter\def\csname GW231008_142521_GSTLALSNR\endcsname{\reviewed{\ensuremath{9.3}}}
\expandafter\def\csname GW231013_135504_GSTLALSNR\endcsname{\reviewed{\text{--}}}
\expandafter\def\csname GW231014_040532_GSTLALSNR\endcsname{\reviewed{\ensuremath{9.0}}}
\expandafter\def\csname GW231018_233037_GSTLALSNR\endcsname{\reviewed{\ensuremath{8.7}}}
\expandafter\def\csname GW231020_142947_GSTLALSNR\endcsname{\reviewed{\ensuremath{11.9}}}
\expandafter\def\csname GW231024_023603_GSTLALSNR\endcsname{\reviewed{\ensuremath{8.3}}}
\expandafter\def\csname GW231025_142306_GSTLALSNR\endcsname{\reviewed{\ensuremath{8.3}}}
\expandafter\def\csname GW231026_130704_GSTLALSNR\endcsname{\reviewed{\ensuremath{8.1}}}
\expandafter\def\csname GW231028_153006_GSTLALSNR\endcsname{\reviewed{\ensuremath{21.0}}}
\expandafter\def\csname GW231029_111508_GSTLALSNR\endcsname{\reviewed{\ensuremath{10.8}}}
\expandafter\def\csname GW231102_052214_GSTLALSNR\endcsname{\reviewed{\text{--}}}
\expandafter\def\csname GW231102_071736_GSTLALSNR\endcsname{\reviewed{\ensuremath{13.8}}}
\expandafter\def\csname GW231102_232433_GSTLALSNR\endcsname{\reviewed{\text{--}}}
\expandafter\def\csname GW231104_133418_GSTLALSNR\endcsname{\reviewed{\ensuremath{11.3}}}
\expandafter\def\csname GW231108_125142_GSTLALSNR\endcsname{\reviewed{\ensuremath{12.6}}}
\expandafter\def\csname GW231110_040320_GSTLALSNR\endcsname{\reviewed{\ensuremath{11.4}}}
\expandafter\def\csname GW231113_062050_GSTLALSNR\endcsname{\reviewed{\ensuremath{8.5}}}
\expandafter\def\csname GW231113_112825_GSTLALSNR\endcsname{\reviewed{\ensuremath{7.8}}}
\expandafter\def\csname GW231113_122623_GSTLALSNR\endcsname{\reviewed{\ensuremath{8.3}}}
\expandafter\def\csname GW231113_150041_GSTLALSNR\endcsname{\reviewed{\ensuremath{7.9}}}
\expandafter\def\csname GW231113_200417_GSTLALSNR\endcsname{\reviewed{\ensuremath{10.3}}}
\expandafter\def\csname GW231114_043211_GSTLALSNR\endcsname{\reviewed{\ensuremath{10.0}}}
\expandafter\def\csname GW231118_005626_GSTLALSNR\endcsname{\reviewed{\ensuremath{10.4}}}
\expandafter\def\csname GW231118_071402_GSTLALSNR\endcsname{\reviewed{\ensuremath{9.2}}}
\expandafter\def\csname GW231118_090602_GSTLALSNR\endcsname{\reviewed{\ensuremath{10.8}}}
\expandafter\def\csname GW231119_075248_GSTLALSNR\endcsname{\reviewed{\ensuremath{8.1}}}
\expandafter\def\csname GW231120_022103_GSTLALSNR\endcsname{\reviewed{\ensuremath{9.6}}}
\expandafter\def\csname GW231123_135430_GSTLALSNR\endcsname{\reviewed{\ensuremath{20.1}}}
\expandafter\def\csname GW231126_010928_GSTLALSNR\endcsname{\reviewed{\ensuremath{8.5}}}
\expandafter\def\csname GW231127_061546_GSTLALSNR\endcsname{\reviewed{\ensuremath{7.9}}}
\expandafter\def\csname GW231127_165300_GSTLALSNR\endcsname{\reviewed{\ensuremath{9.8}}}
\expandafter\def\csname GW231129_081745_GSTLALSNR\endcsname{\reviewed{\ensuremath{8.5}}}
\expandafter\def\csname GW231204_090648_GSTLALSNR\endcsname{\reviewed{\ensuremath{8.4}}}
\expandafter\def\csname GW231206_010629_GSTLALSNR\endcsname{\reviewed{\ensuremath{7.9}}}
\expandafter\def\csname GW231206_233134_GSTLALSNR\endcsname{\reviewed{\ensuremath{11.9}}}
\expandafter\def\csname GW231206_233901_GSTLALSNR\endcsname{\reviewed{\ensuremath{20.7}}}
\expandafter\def\csname GW231213_111417_GSTLALSNR\endcsname{\reviewed{\ensuremath{10.2}}}
\expandafter\def\csname GW231220_173406_GSTLALSNR\endcsname{\reviewed{\ensuremath{7.6}}}
\expandafter\def\csname GW231221_135041_GSTLALSNR\endcsname{\reviewed{\ensuremath{8.4}}}
\expandafter\def\csname GW231223_032836_GSTLALSNR\endcsname{\reviewed{\ensuremath{9.4}}}
\expandafter\def\csname GW231223_075055_GSTLALSNR\endcsname{\reviewed{\ensuremath{9.3}}}
\expandafter\def\csname GW231223_202619_GSTLALSNR\endcsname{\reviewed{\ensuremath{10.1}}}
\expandafter\def\csname GW231224_024321_GSTLALSNR\endcsname{\reviewed{\ensuremath{13.0}}}
\expandafter\def\csname GW231226_101520_GSTLALSNR\endcsname{\reviewed{\ensuremath{34.2}}}
\expandafter\def\csname GW231230_170116_GSTLALSNR\endcsname{\reviewed{\ensuremath{8.0}}}
\expandafter\def\csname GW231231_120147_GSTLALSNR\endcsname{\reviewed{\ensuremath{9.0}}}
\expandafter\def\csname GW231231_154016_GSTLALSNR\endcsname{\reviewed{\ensuremath{13.4}}}
\expandafter\def\csname GW240104_164932_GSTLALSNR\endcsname{\reviewed{\ensuremath{14.8}}}
\expandafter\def\csname GW240105_151143_GSTLALSNR\endcsname{\reviewed{\text{--}}}
\expandafter\def\csname GW240107_013215_GSTLALSNR\endcsname{\reviewed{\ensuremath{9.1}}}
\expandafter\def\csname GW240109_050431_GSTLALSNR\endcsname{\reviewed{\ensuremath{10.4}}}

\expandafter\def\csname GW230517_044807_GSTLALLIVINGSTONSNR\endcsname{\reviewed{\ensuremath{11.1}}}
\expandafter\def\csname GW230518_125908_GSTLALLIVINGSTONSNR\endcsname{\reviewed{\ensuremath{9.3}}}
\expandafter\def\csname GW230528_145129_GSTLALLIVINGSTONSNR\endcsname{\reviewed{\ensuremath{7.8}}}
\expandafter\def\csname GW230529_181500_GSTLALLIVINGSTONSNR\endcsname{\reviewed{\ensuremath{11.8}}}
\expandafter\def\csname GW230531_141100_GSTLALLIVINGSTONSNR\endcsname{\reviewed{\text{--}}}
\expandafter\def\csname GW230601_224134_GSTLALLIVINGSTONSNR\endcsname{\reviewed{\ensuremath{8.2}}}
\expandafter\def\csname GW230603_174756_GSTLALLIVINGSTONSNR\endcsname{\reviewed{\text{--}}}
\expandafter\def\csname GW230605_065343_GSTLALLIVINGSTONSNR\endcsname{\reviewed{\ensuremath{8.3}}}
\expandafter\def\csname GW230606_004305_GSTLALLIVINGSTONSNR\endcsname{\reviewed{\ensuremath{5.4}}}
\expandafter\def\csname GW230606_024545_GSTLALLIVINGSTONSNR\endcsname{\reviewed{\ensuremath{5.2}}}
\expandafter\def\csname GW230606_065320_GSTLALLIVINGSTONSNR\endcsname{\reviewed{\ensuremath{11.8}}}
\expandafter\def\csname GW230608_205047_GSTLALLIVINGSTONSNR\endcsname{\reviewed{\ensuremath{6.2}}}
\expandafter\def\csname GW230609_010824_GSTLALLIVINGSTONSNR\endcsname{\reviewed{\ensuremath{5.8}}}
\expandafter\def\csname GW230609_064958_GSTLALLIVINGSTONSNR\endcsname{\reviewed{\ensuremath{8.2}}}
\expandafter\def\csname GW230610_061439_GSTLALLIVINGSTONSNR\endcsname{\reviewed{\ensuremath{7.2}}}
\expandafter\def\csname GW230615_160825_GSTLALLIVINGSTONSNR\endcsname{\reviewed{\ensuremath{7.2}}}
\expandafter\def\csname GW230618_102550_GSTLALLIVINGSTONSNR\endcsname{\reviewed{\ensuremath{6.3}}}
\expandafter\def\csname GW230624_113103_GSTLALLIVINGSTONSNR\endcsname{\reviewed{\ensuremath{6.3}}}
\expandafter\def\csname GW230624_214944_GSTLALLIVINGSTONSNR\endcsname{\reviewed{\text{--}}}
\expandafter\def\csname GW230625_211655_GSTLALLIVINGSTONSNR\endcsname{\reviewed{\ensuremath{5.5}}}
\expandafter\def\csname GW230627_015337_GSTLALLIVINGSTONSNR\endcsname{\reviewed{\ensuremath{17.8}}}
\expandafter\def\csname GW230628_231200_GSTLALLIVINGSTONSNR\endcsname{\reviewed{\ensuremath{9.3}}}
\expandafter\def\csname GW230630_070659_GSTLALLIVINGSTONSNR\endcsname{\reviewed{\ensuremath{8.7}}}
\expandafter\def\csname GW230630_125806_GSTLALLIVINGSTONSNR\endcsname{\reviewed{\ensuremath{6.0}}}
\expandafter\def\csname GW230630_234532_GSTLALLIVINGSTONSNR\endcsname{\reviewed{\ensuremath{6.4}}}
\expandafter\def\csname GW230702_162025_GSTLALLIVINGSTONSNR\endcsname{\reviewed{\ensuremath{7.0}}}
\expandafter\def\csname GW230702_185453_GSTLALLIVINGSTONSNR\endcsname{\reviewed{\ensuremath{7.6}}}
\expandafter\def\csname GW230704_021211_GSTLALLIVINGSTONSNR\endcsname{\reviewed{\ensuremath{7.9}}}
\expandafter\def\csname GW230704_212616_GSTLALLIVINGSTONSNR\endcsname{\reviewed{\ensuremath{7.0}}}
\expandafter\def\csname GW230706_104333_GSTLALLIVINGSTONSNR\endcsname{\reviewed{\ensuremath{7.3}}}
\expandafter\def\csname GW230707_124047_GSTLALLIVINGSTONSNR\endcsname{\reviewed{\ensuremath{8.4}}}
\expandafter\def\csname GW230708_053705_GSTLALLIVINGSTONSNR\endcsname{\reviewed{\ensuremath{5.4}}}
\expandafter\def\csname GW230708_071859_GSTLALLIVINGSTONSNR\endcsname{\reviewed{\ensuremath{5.6}}}
\expandafter\def\csname GW230708_230935_GSTLALLIVINGSTONSNR\endcsname{\reviewed{\ensuremath{5.9}}}
\expandafter\def\csname GW230709_063445_GSTLALLIVINGSTONSNR\endcsname{\reviewed{\ensuremath{5.5}}}
\expandafter\def\csname GW230709_122727_GSTLALLIVINGSTONSNR\endcsname{\reviewed{\ensuremath{7.1}}}
\expandafter\def\csname GW230712_090405_GSTLALLIVINGSTONSNR\endcsname{\reviewed{\ensuremath{7.2}}}
\expandafter\def\csname GW230717_102139_GSTLALLIVINGSTONSNR\endcsname{\reviewed{\ensuremath{6.1}}}
\expandafter\def\csname GW230721_222634_GSTLALLIVINGSTONSNR\endcsname{\reviewed{\text{--}}}
\expandafter\def\csname GW230723_084820_GSTLALLIVINGSTONSNR\endcsname{\reviewed{\text{--}}}
\expandafter\def\csname GW230723_101834_GSTLALLIVINGSTONSNR\endcsname{\reviewed{\ensuremath{6.6}}}
\expandafter\def\csname GW230726_002940_GSTLALLIVINGSTONSNR\endcsname{\reviewed{\ensuremath{10.5}}}
\expandafter\def\csname GW230728_083628_GSTLALLIVINGSTONSNR\endcsname{\reviewed{\ensuremath{11.7}}}
\expandafter\def\csname GW230729_082317_GSTLALLIVINGSTONSNR\endcsname{\reviewed{\ensuremath{6.4}}}
\expandafter\def\csname GW230731_215307_GSTLALLIVINGSTONSNR\endcsname{\reviewed{\ensuremath{8.8}}}
\expandafter\def\csname GW230803_033412_GSTLALLIVINGSTONSNR\endcsname{\reviewed{\ensuremath{5.5}}}
\expandafter\def\csname GW230805_034249_GSTLALLIVINGSTONSNR\endcsname{\reviewed{\ensuremath{7.0}}}
\expandafter\def\csname GW230806_204041_GSTLALLIVINGSTONSNR\endcsname{\reviewed{\ensuremath{5.4}}}
\expandafter\def\csname GW230807_205045_GSTLALLIVINGSTONSNR\endcsname{\reviewed{\ensuremath{5.6}}}
\expandafter\def\csname GW230811_032116_GSTLALLIVINGSTONSNR\endcsname{\reviewed{\ensuremath{11.0}}}
\expandafter\def\csname GW230814_061920_GSTLALLIVINGSTONSNR\endcsname{\reviewed{\ensuremath{6.2}}}
\expandafter\def\csname GW230814_230901_GSTLALLIVINGSTONSNR\endcsname{\reviewed{\ensuremath{42.3}}}
\expandafter\def\csname GW230817_212349_GSTLALLIVINGSTONSNR\endcsname{\reviewed{\ensuremath{5.2}}}
\expandafter\def\csname GW230819_171910_GSTLALLIVINGSTONSNR\endcsname{\reviewed{\ensuremath{5.6}}}
\expandafter\def\csname GW230820_212515_GSTLALLIVINGSTONSNR\endcsname{\reviewed{\ensuremath{5.1}}}
\expandafter\def\csname GW230822_230337_GSTLALLIVINGSTONSNR\endcsname{\reviewed{\ensuremath{7.0}}}
\expandafter\def\csname GW230823_142524_GSTLALLIVINGSTONSNR\endcsname{\reviewed{\text{--}}}
\expandafter\def\csname GW230824_033047_GSTLALLIVINGSTONSNR\endcsname{\reviewed{\ensuremath{8.0}}}
\expandafter\def\csname GW230824_135331_GSTLALLIVINGSTONSNR\endcsname{\reviewed{\text{--}}}
\expandafter\def\csname GW230825_041334_GSTLALLIVINGSTONSNR\endcsname{\reviewed{\ensuremath{5.1}}}
\expandafter\def\csname GW230830_064744_GSTLALLIVINGSTONSNR\endcsname{\reviewed{\ensuremath{4.1}}}
\expandafter\def\csname GW230831_015414_GSTLALLIVINGSTONSNR\endcsname{\reviewed{\ensuremath{5.2}}}
\expandafter\def\csname GW230831_134621_GSTLALLIVINGSTONSNR\endcsname{\reviewed{\ensuremath{6.9}}}
\expandafter\def\csname GW230902_122814_GSTLALLIVINGSTONSNR\endcsname{\reviewed{\text{--}}}
\expandafter\def\csname GW230902_150325_GSTLALLIVINGSTONSNR\endcsname{\reviewed{\ensuremath{6.6}}}
\expandafter\def\csname GW230902_172430_GSTLALLIVINGSTONSNR\endcsname{\reviewed{\ensuremath{5.9}}}
\expandafter\def\csname GW230902_224555_GSTLALLIVINGSTONSNR\endcsname{\reviewed{\ensuremath{4.0}}}
\expandafter\def\csname GW230904_051013_GSTLALLIVINGSTONSNR\endcsname{\reviewed{\ensuremath{8.0}}}
\expandafter\def\csname GW230904_152545_GSTLALLIVINGSTONSNR\endcsname{\reviewed{\text{--}}}
\expandafter\def\csname GW230911_195324_GSTLALLIVINGSTONSNR\endcsname{\reviewed{\text{--}}}
\expandafter\def\csname GW230914_111401_GSTLALLIVINGSTONSNR\endcsname{\reviewed{\ensuremath{12.2}}}
\expandafter\def\csname GW230919_215712_GSTLALLIVINGSTONSNR\endcsname{\reviewed{\ensuremath{11.1}}}
\expandafter\def\csname GW230920_064709_GSTLALLIVINGSTONSNR\endcsname{\reviewed{\ensuremath{5.0}}}
\expandafter\def\csname GW230920_071124_GSTLALLIVINGSTONSNR\endcsname{\reviewed{\ensuremath{7.2}}}
\expandafter\def\csname GW230922_020344_GSTLALLIVINGSTONSNR\endcsname{\reviewed{\ensuremath{10.4}}}
\expandafter\def\csname GW230922_040658_GSTLALLIVINGSTONSNR\endcsname{\reviewed{\ensuremath{8.7}}}
\expandafter\def\csname GW230924_124453_GSTLALLIVINGSTONSNR\endcsname{\reviewed{\ensuremath{8.8}}}
\expandafter\def\csname GW230925_143957_GSTLALLIVINGSTONSNR\endcsname{\reviewed{\text{--}}}
\expandafter\def\csname GW230927_043729_GSTLALLIVINGSTONSNR\endcsname{\reviewed{\ensuremath{7.0}}}
\expandafter\def\csname GW230927_153832_GSTLALLIVINGSTONSNR\endcsname{\reviewed{\ensuremath{16.0}}}
\expandafter\def\csname GW230928_215827_GSTLALLIVINGSTONSNR\endcsname{\reviewed{\ensuremath{6.7}}}
\expandafter\def\csname GW230930_110730_GSTLALLIVINGSTONSNR\endcsname{\reviewed{\ensuremath{6.1}}}
\expandafter\def\csname GW231001_140220_GSTLALLIVINGSTONSNR\endcsname{\reviewed{\ensuremath{7.4}}}
\expandafter\def\csname GW231002_143916_GSTLALLIVINGSTONSNR\endcsname{\reviewed{\ensuremath{7.3}}}
\expandafter\def\csname GW231004_232346_GSTLALLIVINGSTONSNR\endcsname{\reviewed{\ensuremath{6.8}}}
\expandafter\def\csname GW231005_021030_GSTLALLIVINGSTONSNR\endcsname{\reviewed{\ensuremath{6.9}}}
\expandafter\def\csname GW231005_091549_GSTLALLIVINGSTONSNR\endcsname{\reviewed{\ensuremath{6.2}}}
\expandafter\def\csname GW231005_144455_GSTLALLIVINGSTONSNR\endcsname{\reviewed{\text{--}}}
\expandafter\def\csname GW231007_134720_GSTLALLIVINGSTONSNR\endcsname{\reviewed{\ensuremath{7.1}}}
\expandafter\def\csname GW231008_142521_GSTLALLIVINGSTONSNR\endcsname{\reviewed{\ensuremath{6.5}}}
\expandafter\def\csname GW231013_135504_GSTLALLIVINGSTONSNR\endcsname{\reviewed{\text{--}}}
\expandafter\def\csname GW231014_040532_GSTLALLIVINGSTONSNR\endcsname{\reviewed{\ensuremath{6.8}}}
\expandafter\def\csname GW231018_233037_GSTLALLIVINGSTONSNR\endcsname{\reviewed{\ensuremath{6.8}}}
\expandafter\def\csname GW231020_142947_GSTLALLIVINGSTONSNR\endcsname{\reviewed{\ensuremath{6.4}}}
\expandafter\def\csname GW231024_023603_GSTLALLIVINGSTONSNR\endcsname{\reviewed{\ensuremath{5.2}}}
\expandafter\def\csname GW231025_142306_GSTLALLIVINGSTONSNR\endcsname{\reviewed{\ensuremath{6.1}}}
\expandafter\def\csname GW231026_130704_GSTLALLIVINGSTONSNR\endcsname{\reviewed{\ensuremath{5.6}}}
\expandafter\def\csname GW231028_153006_GSTLALLIVINGSTONSNR\endcsname{\reviewed{\ensuremath{17.2}}}
\expandafter\def\csname GW231029_111508_GSTLALLIVINGSTONSNR\endcsname{\reviewed{\ensuremath{10.8}}}
\expandafter\def\csname GW231102_052214_GSTLALLIVINGSTONSNR\endcsname{\reviewed{\text{--}}}
\expandafter\def\csname GW231102_071736_GSTLALLIVINGSTONSNR\endcsname{\reviewed{\ensuremath{9.7}}}
\expandafter\def\csname GW231102_232433_GSTLALLIVINGSTONSNR\endcsname{\reviewed{\text{--}}}
\expandafter\def\csname GW231104_133418_GSTLALLIVINGSTONSNR\endcsname{\reviewed{\ensuremath{8.3}}}
\expandafter\def\csname GW231108_125142_GSTLALLIVINGSTONSNR\endcsname{\reviewed{\ensuremath{9.7}}}
\expandafter\def\csname GW231110_040320_GSTLALLIVINGSTONSNR\endcsname{\reviewed{\ensuremath{9.2}}}
\expandafter\def\csname GW231113_062050_GSTLALLIVINGSTONSNR\endcsname{\reviewed{\ensuremath{5.3}}}
\expandafter\def\csname GW231113_112825_GSTLALLIVINGSTONSNR\endcsname{\reviewed{\ensuremath{6.5}}}
\expandafter\def\csname GW231113_122623_GSTLALLIVINGSTONSNR\endcsname{\reviewed{\ensuremath{6.2}}}
\expandafter\def\csname GW231113_150041_GSTLALLIVINGSTONSNR\endcsname{\reviewed{\ensuremath{4.6}}}
\expandafter\def\csname GW231113_200417_GSTLALLIVINGSTONSNR\endcsname{\reviewed{\ensuremath{6.3}}}
\expandafter\def\csname GW231114_043211_GSTLALLIVINGSTONSNR\endcsname{\reviewed{\ensuremath{6.7}}}
\expandafter\def\csname GW231118_005626_GSTLALLIVINGSTONSNR\endcsname{\reviewed{\ensuremath{7.2}}}
\expandafter\def\csname GW231118_071402_GSTLALLIVINGSTONSNR\endcsname{\reviewed{\ensuremath{5.9}}}
\expandafter\def\csname GW231118_090602_GSTLALLIVINGSTONSNR\endcsname{\reviewed{\ensuremath{7.4}}}
\expandafter\def\csname GW231119_075248_GSTLALLIVINGSTONSNR\endcsname{\reviewed{\ensuremath{6.0}}}
\expandafter\def\csname GW231120_022103_GSTLALLIVINGSTONSNR\endcsname{\reviewed{\ensuremath{7.7}}}
\expandafter\def\csname GW231123_135430_GSTLALLIVINGSTONSNR\endcsname{\reviewed{\ensuremath{15.2}}}
\expandafter\def\csname GW231126_010928_GSTLALLIVINGSTONSNR\endcsname{\reviewed{\ensuremath{5.2}}}
\expandafter\def\csname GW231127_061546_GSTLALLIVINGSTONSNR\endcsname{\reviewed{\ensuremath{4.2}}}
\expandafter\def\csname GW231127_165300_GSTLALLIVINGSTONSNR\endcsname{\reviewed{\ensuremath{5.6}}}
\expandafter\def\csname GW231129_081745_GSTLALLIVINGSTONSNR\endcsname{\reviewed{\ensuremath{5.1}}}
\expandafter\def\csname GW231204_090648_GSTLALLIVINGSTONSNR\endcsname{\reviewed{\ensuremath{5.8}}}
\expandafter\def\csname GW231206_010629_GSTLALLIVINGSTONSNR\endcsname{\reviewed{\ensuremath{5.3}}}
\expandafter\def\csname GW231206_233134_GSTLALLIVINGSTONSNR\endcsname{\reviewed{\ensuremath{9.6}}}
\expandafter\def\csname GW231206_233901_GSTLALLIVINGSTONSNR\endcsname{\reviewed{\ensuremath{16.9}}}
\expandafter\def\csname GW231213_111417_GSTLALLIVINGSTONSNR\endcsname{\reviewed{\ensuremath{8.0}}}
\expandafter\def\csname GW231220_173406_GSTLALLIVINGSTONSNR\endcsname{\reviewed{\ensuremath{5.4}}}
\expandafter\def\csname GW231221_135041_GSTLALLIVINGSTONSNR\endcsname{\reviewed{\ensuremath{4.5}}}
\expandafter\def\csname GW231223_032836_GSTLALLIVINGSTONSNR\endcsname{\reviewed{\ensuremath{6.8}}}
\expandafter\def\csname GW231223_075055_GSTLALLIVINGSTONSNR\endcsname{\reviewed{\ensuremath{6.2}}}
\expandafter\def\csname GW231223_202619_GSTLALLIVINGSTONSNR\endcsname{\reviewed{\text{--}}}
\expandafter\def\csname GW231224_024321_GSTLALLIVINGSTONSNR\endcsname{\reviewed{\ensuremath{10.2}}}
\expandafter\def\csname GW231226_101520_GSTLALLIVINGSTONSNR\endcsname{\reviewed{\ensuremath{22.0}}}
\expandafter\def\csname GW231230_170116_GSTLALLIVINGSTONSNR\endcsname{\reviewed{\ensuremath{4.7}}}
\expandafter\def\csname GW231231_120147_GSTLALLIVINGSTONSNR\endcsname{\reviewed{\ensuremath{5.7}}}
\expandafter\def\csname GW231231_154016_GSTLALLIVINGSTONSNR\endcsname{\reviewed{\text{--}}}
\expandafter\def\csname GW240104_164932_GSTLALLIVINGSTONSNR\endcsname{\reviewed{\text{--}}}
\expandafter\def\csname GW240105_151143_GSTLALLIVINGSTONSNR\endcsname{\reviewed{\text{--}}}
\expandafter\def\csname GW240107_013215_GSTLALLIVINGSTONSNR\endcsname{\reviewed{\ensuremath{5.6}}}
\expandafter\def\csname GW240109_050431_GSTLALLIVINGSTONSNR\endcsname{\reviewed{\text{--}}}

\expandafter\def\csname GW230517_044807_GSTLALHANFORDSNR\endcsname{\reviewed{\ensuremath{4.0}}}
\expandafter\def\csname GW230518_125908_GSTLALHANFORDSNR\endcsname{\reviewed{\ensuremath{10.0}}}
\expandafter\def\csname GW230528_145129_GSTLALHANFORDSNR\endcsname{\reviewed{\ensuremath{4.0}}}
\expandafter\def\csname GW230529_181500_GSTLALHANFORDSNR\endcsname{\reviewed{\text{--}}}
\expandafter\def\csname GW230531_141100_GSTLALHANFORDSNR\endcsname{\reviewed{\text{--}}}
\expandafter\def\csname GW230601_224134_GSTLALHANFORDSNR\endcsname{\reviewed{\ensuremath{8.6}}}
\expandafter\def\csname GW230603_174756_GSTLALHANFORDSNR\endcsname{\reviewed{\text{--}}}
\expandafter\def\csname GW230605_065343_GSTLALHANFORDSNR\endcsname{\reviewed{\ensuremath{6.8}}}
\expandafter\def\csname GW230606_004305_GSTLALHANFORDSNR\endcsname{\reviewed{\ensuremath{9.4}}}
\expandafter\def\csname GW230606_024545_GSTLALHANFORDSNR\endcsname{\reviewed{\ensuremath{5.2}}}
\expandafter\def\csname GW230606_065320_GSTLALHANFORDSNR\endcsname{\reviewed{\ensuremath{4.6}}}
\expandafter\def\csname GW230608_205047_GSTLALHANFORDSNR\endcsname{\reviewed{\ensuremath{8.2}}}
\expandafter\def\csname GW230609_010824_GSTLALHANFORDSNR\endcsname{\reviewed{\ensuremath{5.3}}}
\expandafter\def\csname GW230609_064958_GSTLALHANFORDSNR\endcsname{\reviewed{\ensuremath{5.6}}}
\expandafter\def\csname GW230610_061439_GSTLALHANFORDSNR\endcsname{\reviewed{\ensuremath{4.1}}}
\expandafter\def\csname GW230615_160825_GSTLALHANFORDSNR\endcsname{\reviewed{\ensuremath{4.0}}}
\expandafter\def\csname GW230618_102550_GSTLALHANFORDSNR\endcsname{\reviewed{\ensuremath{4.6}}}
\expandafter\def\csname GW230624_113103_GSTLALHANFORDSNR\endcsname{\reviewed{\ensuremath{7.8}}}
\expandafter\def\csname GW230624_214944_GSTLALHANFORDSNR\endcsname{\reviewed{\ensuremath{10.1}}}
\expandafter\def\csname GW230625_211655_GSTLALHANFORDSNR\endcsname{\reviewed{\ensuremath{5.8}}}
\expandafter\def\csname GW230627_015337_GSTLALHANFORDSNR\endcsname{\reviewed{\ensuremath{22.1}}}
\expandafter\def\csname GW230628_231200_GSTLALHANFORDSNR\endcsname{\reviewed{\ensuremath{12.2}}}
\expandafter\def\csname GW230630_070659_GSTLALHANFORDSNR\endcsname{\reviewed{\ensuremath{4.4}}}
\expandafter\def\csname GW230630_125806_GSTLALHANFORDSNR\endcsname{\reviewed{\ensuremath{5.4}}}
\expandafter\def\csname GW230630_234532_GSTLALHANFORDSNR\endcsname{\reviewed{\ensuremath{7.3}}}
\expandafter\def\csname GW230702_162025_GSTLALHANFORDSNR\endcsname{\reviewed{\ensuremath{4.9}}}
\expandafter\def\csname GW230702_185453_GSTLALHANFORDSNR\endcsname{\reviewed{\ensuremath{6.2}}}
\expandafter\def\csname GW230704_021211_GSTLALHANFORDSNR\endcsname{\reviewed{\ensuremath{5.0}}}
\expandafter\def\csname GW230704_212616_GSTLALHANFORDSNR\endcsname{\reviewed{\ensuremath{4.5}}}
\expandafter\def\csname GW230706_104333_GSTLALHANFORDSNR\endcsname{\reviewed{\ensuremath{5.7}}}
\expandafter\def\csname GW230707_124047_GSTLALHANFORDSNR\endcsname{\reviewed{\ensuremath{5.7}}}
\expandafter\def\csname GW230708_053705_GSTLALHANFORDSNR\endcsname{\reviewed{\ensuremath{6.7}}}
\expandafter\def\csname GW230708_071859_GSTLALHANFORDSNR\endcsname{\reviewed{\ensuremath{5.8}}}
\expandafter\def\csname GW230708_230935_GSTLALHANFORDSNR\endcsname{\reviewed{\ensuremath{7.6}}}
\expandafter\def\csname GW230709_063445_GSTLALHANFORDSNR\endcsname{\reviewed{\ensuremath{4.9}}}
\expandafter\def\csname GW230709_122727_GSTLALHANFORDSNR\endcsname{\reviewed{\ensuremath{6.9}}}
\expandafter\def\csname GW230712_090405_GSTLALHANFORDSNR\endcsname{\reviewed{\ensuremath{4.0}}}
\expandafter\def\csname GW230717_102139_GSTLALHANFORDSNR\endcsname{\reviewed{\ensuremath{4.9}}}
\expandafter\def\csname GW230721_222634_GSTLALHANFORDSNR\endcsname{\reviewed{\text{--}}}
\expandafter\def\csname GW230723_084820_GSTLALHANFORDSNR\endcsname{\reviewed{\text{--}}}
\expandafter\def\csname GW230723_101834_GSTLALHANFORDSNR\endcsname{\reviewed{\ensuremath{7.4}}}
\expandafter\def\csname GW230726_002940_GSTLALHANFORDSNR\endcsname{\reviewed{\text{--}}}
\expandafter\def\csname GW230728_083628_GSTLALHANFORDSNR\endcsname{\reviewed{\ensuremath{6.0}}}
\expandafter\def\csname GW230729_082317_GSTLALHANFORDSNR\endcsname{\reviewed{\ensuremath{7.0}}}
\expandafter\def\csname GW230731_215307_GSTLALHANFORDSNR\endcsname{\reviewed{\ensuremath{8.5}}}
\expandafter\def\csname GW230803_033412_GSTLALHANFORDSNR\endcsname{\reviewed{\ensuremath{5.8}}}
\expandafter\def\csname GW230805_034249_GSTLALHANFORDSNR\endcsname{\reviewed{\ensuremath{6.1}}}
\expandafter\def\csname GW230806_204041_GSTLALHANFORDSNR\endcsname{\reviewed{\ensuremath{7.3}}}
\expandafter\def\csname GW230807_205045_GSTLALHANFORDSNR\endcsname{\reviewed{\ensuremath{5.9}}}
\expandafter\def\csname GW230811_032116_GSTLALHANFORDSNR\endcsname{\reviewed{\ensuremath{6.7}}}
\expandafter\def\csname GW230814_061920_GSTLALHANFORDSNR\endcsname{\reviewed{\ensuremath{8.1}}}
\expandafter\def\csname GW230814_230901_GSTLALHANFORDSNR\endcsname{\reviewed{\text{--}}}
\expandafter\def\csname GW230817_212349_GSTLALHANFORDSNR\endcsname{\reviewed{\ensuremath{5.5}}}
\expandafter\def\csname GW230819_171910_GSTLALHANFORDSNR\endcsname{\reviewed{\ensuremath{7.1}}}
\expandafter\def\csname GW230820_212515_GSTLALHANFORDSNR\endcsname{\reviewed{\ensuremath{7.5}}}
\expandafter\def\csname GW230822_230337_GSTLALHANFORDSNR\endcsname{\reviewed{\ensuremath{4.1}}}
\expandafter\def\csname GW230823_142524_GSTLALHANFORDSNR\endcsname{\reviewed{\text{--}}}
\expandafter\def\csname GW230824_033047_GSTLALHANFORDSNR\endcsname{\reviewed{\ensuremath{6.8}}}
\expandafter\def\csname GW230824_135331_GSTLALHANFORDSNR\endcsname{\reviewed{\text{--}}}
\expandafter\def\csname GW230825_041334_GSTLALHANFORDSNR\endcsname{\reviewed{\ensuremath{7.1}}}
\expandafter\def\csname GW230830_064744_GSTLALHANFORDSNR\endcsname{\reviewed{\ensuremath{7.4}}}
\expandafter\def\csname GW230831_015414_GSTLALHANFORDSNR\endcsname{\reviewed{\ensuremath{6.9}}}
\expandafter\def\csname GW230831_134621_GSTLALHANFORDSNR\endcsname{\reviewed{\ensuremath{5.5}}}
\expandafter\def\csname GW230902_122814_GSTLALHANFORDSNR\endcsname{\reviewed{\text{--}}}
\expandafter\def\csname GW230902_150325_GSTLALHANFORDSNR\endcsname{\reviewed{\ensuremath{4.2}}}
\expandafter\def\csname GW230902_172430_GSTLALHANFORDSNR\endcsname{\reviewed{\ensuremath{6.0}}}
\expandafter\def\csname GW230902_224555_GSTLALHANFORDSNR\endcsname{\reviewed{\ensuremath{6.2}}}
\expandafter\def\csname GW230904_051013_GSTLALHANFORDSNR\endcsname{\reviewed{\ensuremath{6.8}}}
\expandafter\def\csname GW230904_152545_GSTLALHANFORDSNR\endcsname{\reviewed{\text{--}}}
\expandafter\def\csname GW230911_195324_GSTLALHANFORDSNR\endcsname{\reviewed{\ensuremath{10.7}}}
\expandafter\def\csname GW230914_111401_GSTLALHANFORDSNR\endcsname{\reviewed{\ensuremath{10.2}}}
\expandafter\def\csname GW230919_215712_GSTLALHANFORDSNR\endcsname{\reviewed{\ensuremath{11.9}}}
\expandafter\def\csname GW230920_064709_GSTLALHANFORDSNR\endcsname{\reviewed{\ensuremath{8.0}}}
\expandafter\def\csname GW230920_071124_GSTLALHANFORDSNR\endcsname{\reviewed{\ensuremath{7.1}}}
\expandafter\def\csname GW230922_020344_GSTLALHANFORDSNR\endcsname{\reviewed{\ensuremath{6.6}}}
\expandafter\def\csname GW230922_040658_GSTLALHANFORDSNR\endcsname{\reviewed{\ensuremath{7.6}}}
\expandafter\def\csname GW230924_124453_GSTLALHANFORDSNR\endcsname{\reviewed{\ensuremath{9.9}}}
\expandafter\def\csname GW230925_143957_GSTLALHANFORDSNR\endcsname{\reviewed{\text{--}}}
\expandafter\def\csname GW230927_043729_GSTLALHANFORDSNR\endcsname{\reviewed{\ensuremath{8.9}}}
\expandafter\def\csname GW230927_153832_GSTLALHANFORDSNR\endcsname{\reviewed{\ensuremath{11.8}}}
\expandafter\def\csname GW230928_215827_GSTLALHANFORDSNR\endcsname{\reviewed{\ensuremath{6.7}}}
\expandafter\def\csname GW230930_110730_GSTLALHANFORDSNR\endcsname{\reviewed{\ensuremath{5.9}}}
\expandafter\def\csname GW231001_140220_GSTLALHANFORDSNR\endcsname{\reviewed{\ensuremath{7.2}}}
\expandafter\def\csname GW231002_143916_GSTLALHANFORDSNR\endcsname{\reviewed{\ensuremath{5.0}}}
\expandafter\def\csname GW231004_232346_GSTLALHANFORDSNR\endcsname{\reviewed{\ensuremath{4.0}}}
\expandafter\def\csname GW231005_021030_GSTLALHANFORDSNR\endcsname{\reviewed{\ensuremath{6.2}}}
\expandafter\def\csname GW231005_091549_GSTLALHANFORDSNR\endcsname{\reviewed{\ensuremath{6.3}}}
\expandafter\def\csname GW231005_144455_GSTLALHANFORDSNR\endcsname{\reviewed{\text{--}}}
\expandafter\def\csname GW231007_134720_GSTLALHANFORDSNR\endcsname{\reviewed{\ensuremath{4.0}}}
\expandafter\def\csname GW231008_142521_GSTLALHANFORDSNR\endcsname{\reviewed{\ensuremath{6.7}}}
\expandafter\def\csname GW231013_135504_GSTLALHANFORDSNR\endcsname{\reviewed{\text{--}}}
\expandafter\def\csname GW231014_040532_GSTLALHANFORDSNR\endcsname{\reviewed{\ensuremath{5.9}}}
\expandafter\def\csname GW231018_233037_GSTLALHANFORDSNR\endcsname{\reviewed{\ensuremath{5.4}}}
\expandafter\def\csname GW231020_142947_GSTLALHANFORDSNR\endcsname{\reviewed{\ensuremath{10.0}}}
\expandafter\def\csname GW231024_023603_GSTLALHANFORDSNR\endcsname{\reviewed{\ensuremath{6.5}}}
\expandafter\def\csname GW231025_142306_GSTLALHANFORDSNR\endcsname{\reviewed{\ensuremath{5.6}}}
\expandafter\def\csname GW231026_130704_GSTLALHANFORDSNR\endcsname{\reviewed{\ensuremath{5.9}}}
\expandafter\def\csname GW231028_153006_GSTLALHANFORDSNR\endcsname{\reviewed{\ensuremath{12.0}}}
\expandafter\def\csname GW231029_111508_GSTLALHANFORDSNR\endcsname{\reviewed{\text{--}}}
\expandafter\def\csname GW231102_052214_GSTLALHANFORDSNR\endcsname{\reviewed{\text{--}}}
\expandafter\def\csname GW231102_071736_GSTLALHANFORDSNR\endcsname{\reviewed{\ensuremath{9.8}}}
\expandafter\def\csname GW231102_232433_GSTLALHANFORDSNR\endcsname{\reviewed{\text{--}}}
\expandafter\def\csname GW231104_133418_GSTLALHANFORDSNR\endcsname{\reviewed{\ensuremath{7.7}}}
\expandafter\def\csname GW231108_125142_GSTLALHANFORDSNR\endcsname{\reviewed{\ensuremath{8.1}}}
\expandafter\def\csname GW231110_040320_GSTLALHANFORDSNR\endcsname{\reviewed{\ensuremath{6.7}}}
\expandafter\def\csname GW231113_062050_GSTLALHANFORDSNR\endcsname{\reviewed{\ensuremath{6.7}}}
\expandafter\def\csname GW231113_112825_GSTLALHANFORDSNR\endcsname{\reviewed{\ensuremath{4.3}}}
\expandafter\def\csname GW231113_122623_GSTLALHANFORDSNR\endcsname{\reviewed{\ensuremath{5.6}}}
\expandafter\def\csname GW231113_150041_GSTLALHANFORDSNR\endcsname{\reviewed{\ensuremath{6.5}}}
\expandafter\def\csname GW231113_200417_GSTLALHANFORDSNR\endcsname{\reviewed{\ensuremath{8.1}}}
\expandafter\def\csname GW231114_043211_GSTLALHANFORDSNR\endcsname{\reviewed{\ensuremath{7.4}}}
\expandafter\def\csname GW231118_005626_GSTLALHANFORDSNR\endcsname{\reviewed{\ensuremath{7.5}}}
\expandafter\def\csname GW231118_071402_GSTLALHANFORDSNR\endcsname{\reviewed{\ensuremath{7.1}}}
\expandafter\def\csname GW231118_090602_GSTLALHANFORDSNR\endcsname{\reviewed{\ensuremath{7.8}}}
\expandafter\def\csname GW231119_075248_GSTLALHANFORDSNR\endcsname{\reviewed{\ensuremath{5.4}}}
\expandafter\def\csname GW231120_022103_GSTLALHANFORDSNR\endcsname{\reviewed{\ensuremath{5.7}}}
\expandafter\def\csname GW231123_135430_GSTLALHANFORDSNR\endcsname{\reviewed{\ensuremath{13.1}}}
\expandafter\def\csname GW231126_010928_GSTLALHANFORDSNR\endcsname{\reviewed{\ensuremath{6.8}}}
\expandafter\def\csname GW231127_061546_GSTLALHANFORDSNR\endcsname{\reviewed{\ensuremath{6.7}}}
\expandafter\def\csname GW231127_165300_GSTLALHANFORDSNR\endcsname{\reviewed{\ensuremath{8.0}}}
\expandafter\def\csname GW231129_081745_GSTLALHANFORDSNR\endcsname{\reviewed{\ensuremath{6.7}}}
\expandafter\def\csname GW231204_090648_GSTLALHANFORDSNR\endcsname{\reviewed{\ensuremath{6.1}}}
\expandafter\def\csname GW231206_010629_GSTLALHANFORDSNR\endcsname{\reviewed{\ensuremath{5.8}}}
\expandafter\def\csname GW231206_233134_GSTLALHANFORDSNR\endcsname{\reviewed{\ensuremath{7.0}}}
\expandafter\def\csname GW231206_233901_GSTLALHANFORDSNR\endcsname{\reviewed{\ensuremath{12.1}}}
\expandafter\def\csname GW231213_111417_GSTLALHANFORDSNR\endcsname{\reviewed{\ensuremath{6.3}}}
\expandafter\def\csname GW231220_173406_GSTLALHANFORDSNR\endcsname{\reviewed{\ensuremath{5.3}}}
\expandafter\def\csname GW231221_135041_GSTLALHANFORDSNR\endcsname{\reviewed{\ensuremath{7.1}}}
\expandafter\def\csname GW231223_032836_GSTLALHANFORDSNR\endcsname{\reviewed{\ensuremath{6.5}}}
\expandafter\def\csname GW231223_075055_GSTLALHANFORDSNR\endcsname{\reviewed{\ensuremath{7.0}}}
\expandafter\def\csname GW231223_202619_GSTLALHANFORDSNR\endcsname{\reviewed{\ensuremath{10.1}}}
\expandafter\def\csname GW231224_024321_GSTLALHANFORDSNR\endcsname{\reviewed{\ensuremath{8.1}}}
\expandafter\def\csname GW231226_101520_GSTLALHANFORDSNR\endcsname{\reviewed{\ensuremath{26.2}}}
\expandafter\def\csname GW231230_170116_GSTLALHANFORDSNR\endcsname{\reviewed{\ensuremath{6.4}}}
\expandafter\def\csname GW231231_120147_GSTLALHANFORDSNR\endcsname{\reviewed{\ensuremath{7.0}}}
\expandafter\def\csname GW231231_154016_GSTLALHANFORDSNR\endcsname{\reviewed{\ensuremath{13.4}}}
\expandafter\def\csname GW240104_164932_GSTLALHANFORDSNR\endcsname{\reviewed{\ensuremath{14.8}}}
\expandafter\def\csname GW240105_151143_GSTLALHANFORDSNR\endcsname{\reviewed{\text{--}}}
\expandafter\def\csname GW240107_013215_GSTLALHANFORDSNR\endcsname{\reviewed{\ensuremath{7.1}}}
\expandafter\def\csname GW240109_050431_GSTLALHANFORDSNR\endcsname{\reviewed{\ensuremath{10.4}}}

\expandafter\def\csname GW230517_044807_GSTLALVIRGOSNR\endcsname{\reviewed{\text{--}}}
\expandafter\def\csname GW230518_125908_GSTLALVIRGOSNR\endcsname{\reviewed{\text{--}}}
\expandafter\def\csname GW230528_145129_GSTLALVIRGOSNR\endcsname{\reviewed{\text{--}}}
\expandafter\def\csname GW230529_181500_GSTLALVIRGOSNR\endcsname{\reviewed{\text{--}}}
\expandafter\def\csname GW230531_141100_GSTLALVIRGOSNR\endcsname{\reviewed{\text{--}}}
\expandafter\def\csname GW230601_224134_GSTLALVIRGOSNR\endcsname{\reviewed{\text{--}}}
\expandafter\def\csname GW230603_174756_GSTLALVIRGOSNR\endcsname{\reviewed{\text{--}}}
\expandafter\def\csname GW230605_065343_GSTLALVIRGOSNR\endcsname{\reviewed{\text{--}}}
\expandafter\def\csname GW230606_004305_GSTLALVIRGOSNR\endcsname{\reviewed{\text{--}}}
\expandafter\def\csname GW230606_024545_GSTLALVIRGOSNR\endcsname{\reviewed{\text{--}}}
\expandafter\def\csname GW230606_065320_GSTLALVIRGOSNR\endcsname{\reviewed{\text{--}}}
\expandafter\def\csname GW230608_205047_GSTLALVIRGOSNR\endcsname{\reviewed{\text{--}}}
\expandafter\def\csname GW230609_010824_GSTLALVIRGOSNR\endcsname{\reviewed{\text{--}}}
\expandafter\def\csname GW230609_064958_GSTLALVIRGOSNR\endcsname{\reviewed{\text{--}}}
\expandafter\def\csname GW230610_061439_GSTLALVIRGOSNR\endcsname{\reviewed{\text{--}}}
\expandafter\def\csname GW230615_160825_GSTLALVIRGOSNR\endcsname{\reviewed{\text{--}}}
\expandafter\def\csname GW230618_102550_GSTLALVIRGOSNR\endcsname{\reviewed{\text{--}}}
\expandafter\def\csname GW230624_113103_GSTLALVIRGOSNR\endcsname{\reviewed{\text{--}}}
\expandafter\def\csname GW230624_214944_GSTLALVIRGOSNR\endcsname{\reviewed{\text{--}}}
\expandafter\def\csname GW230625_211655_GSTLALVIRGOSNR\endcsname{\reviewed{\text{--}}}
\expandafter\def\csname GW230627_015337_GSTLALVIRGOSNR\endcsname{\reviewed{\text{--}}}
\expandafter\def\csname GW230628_231200_GSTLALVIRGOSNR\endcsname{\reviewed{\text{--}}}
\expandafter\def\csname GW230630_070659_GSTLALVIRGOSNR\endcsname{\reviewed{\text{--}}}
\expandafter\def\csname GW230630_125806_GSTLALVIRGOSNR\endcsname{\reviewed{\text{--}}}
\expandafter\def\csname GW230630_234532_GSTLALVIRGOSNR\endcsname{\reviewed{\text{--}}}
\expandafter\def\csname GW230702_162025_GSTLALVIRGOSNR\endcsname{\reviewed{\text{--}}}
\expandafter\def\csname GW230702_185453_GSTLALVIRGOSNR\endcsname{\reviewed{\text{--}}}
\expandafter\def\csname GW230704_021211_GSTLALVIRGOSNR\endcsname{\reviewed{\text{--}}}
\expandafter\def\csname GW230704_212616_GSTLALVIRGOSNR\endcsname{\reviewed{\text{--}}}
\expandafter\def\csname GW230706_104333_GSTLALVIRGOSNR\endcsname{\reviewed{\text{--}}}
\expandafter\def\csname GW230707_124047_GSTLALVIRGOSNR\endcsname{\reviewed{\text{--}}}
\expandafter\def\csname GW230708_053705_GSTLALVIRGOSNR\endcsname{\reviewed{\text{--}}}
\expandafter\def\csname GW230708_071859_GSTLALVIRGOSNR\endcsname{\reviewed{\text{--}}}
\expandafter\def\csname GW230708_230935_GSTLALVIRGOSNR\endcsname{\reviewed{\text{--}}}
\expandafter\def\csname GW230709_063445_GSTLALVIRGOSNR\endcsname{\reviewed{\text{--}}}
\expandafter\def\csname GW230709_122727_GSTLALVIRGOSNR\endcsname{\reviewed{\text{--}}}
\expandafter\def\csname GW230712_090405_GSTLALVIRGOSNR\endcsname{\reviewed{\text{--}}}
\expandafter\def\csname GW230717_102139_GSTLALVIRGOSNR\endcsname{\reviewed{\text{--}}}
\expandafter\def\csname GW230721_222634_GSTLALVIRGOSNR\endcsname{\reviewed{\text{--}}}
\expandafter\def\csname GW230723_084820_GSTLALVIRGOSNR\endcsname{\reviewed{\text{--}}}
\expandafter\def\csname GW230723_101834_GSTLALVIRGOSNR\endcsname{\reviewed{\text{--}}}
\expandafter\def\csname GW230726_002940_GSTLALVIRGOSNR\endcsname{\reviewed{\text{--}}}
\expandafter\def\csname GW230728_083628_GSTLALVIRGOSNR\endcsname{\reviewed{\text{--}}}
\expandafter\def\csname GW230729_082317_GSTLALVIRGOSNR\endcsname{\reviewed{\text{--}}}
\expandafter\def\csname GW230731_215307_GSTLALVIRGOSNR\endcsname{\reviewed{\text{--}}}
\expandafter\def\csname GW230803_033412_GSTLALVIRGOSNR\endcsname{\reviewed{\text{--}}}
\expandafter\def\csname GW230805_034249_GSTLALVIRGOSNR\endcsname{\reviewed{\text{--}}}
\expandafter\def\csname GW230806_204041_GSTLALVIRGOSNR\endcsname{\reviewed{\text{--}}}
\expandafter\def\csname GW230807_205045_GSTLALVIRGOSNR\endcsname{\reviewed{\text{--}}}
\expandafter\def\csname GW230811_032116_GSTLALVIRGOSNR\endcsname{\reviewed{\text{--}}}
\expandafter\def\csname GW230814_061920_GSTLALVIRGOSNR\endcsname{\reviewed{\text{--}}}
\expandafter\def\csname GW230814_230901_GSTLALVIRGOSNR\endcsname{\reviewed{\text{--}}}
\expandafter\def\csname GW230817_212349_GSTLALVIRGOSNR\endcsname{\reviewed{\text{--}}}
\expandafter\def\csname GW230819_171910_GSTLALVIRGOSNR\endcsname{\reviewed{\text{--}}}
\expandafter\def\csname GW230820_212515_GSTLALVIRGOSNR\endcsname{\reviewed{\text{--}}}
\expandafter\def\csname GW230822_230337_GSTLALVIRGOSNR\endcsname{\reviewed{\text{--}}}
\expandafter\def\csname GW230823_142524_GSTLALVIRGOSNR\endcsname{\reviewed{\text{--}}}
\expandafter\def\csname GW230824_033047_GSTLALVIRGOSNR\endcsname{\reviewed{\text{--}}}
\expandafter\def\csname GW230824_135331_GSTLALVIRGOSNR\endcsname{\reviewed{\text{--}}}
\expandafter\def\csname GW230825_041334_GSTLALVIRGOSNR\endcsname{\reviewed{\text{--}}}
\expandafter\def\csname GW230830_064744_GSTLALVIRGOSNR\endcsname{\reviewed{\text{--}}}
\expandafter\def\csname GW230831_015414_GSTLALVIRGOSNR\endcsname{\reviewed{\text{--}}}
\expandafter\def\csname GW230831_134621_GSTLALVIRGOSNR\endcsname{\reviewed{\text{--}}}
\expandafter\def\csname GW230902_122814_GSTLALVIRGOSNR\endcsname{\reviewed{\text{--}}}
\expandafter\def\csname GW230902_150325_GSTLALVIRGOSNR\endcsname{\reviewed{\text{--}}}
\expandafter\def\csname GW230902_172430_GSTLALVIRGOSNR\endcsname{\reviewed{\text{--}}}
\expandafter\def\csname GW230902_224555_GSTLALVIRGOSNR\endcsname{\reviewed{\text{--}}}
\expandafter\def\csname GW230904_051013_GSTLALVIRGOSNR\endcsname{\reviewed{\text{--}}}
\expandafter\def\csname GW230904_152545_GSTLALVIRGOSNR\endcsname{\reviewed{\text{--}}}
\expandafter\def\csname GW230911_195324_GSTLALVIRGOSNR\endcsname{\reviewed{\text{--}}}
\expandafter\def\csname GW230914_111401_GSTLALVIRGOSNR\endcsname{\reviewed{\text{--}}}
\expandafter\def\csname GW230919_215712_GSTLALVIRGOSNR\endcsname{\reviewed{\text{--}}}
\expandafter\def\csname GW230920_064709_GSTLALVIRGOSNR\endcsname{\reviewed{\text{--}}}
\expandafter\def\csname GW230920_071124_GSTLALVIRGOSNR\endcsname{\reviewed{\text{--}}}
\expandafter\def\csname GW230922_020344_GSTLALVIRGOSNR\endcsname{\reviewed{\text{--}}}
\expandafter\def\csname GW230922_040658_GSTLALVIRGOSNR\endcsname{\reviewed{\text{--}}}
\expandafter\def\csname GW230924_124453_GSTLALVIRGOSNR\endcsname{\reviewed{\text{--}}}
\expandafter\def\csname GW230925_143957_GSTLALVIRGOSNR\endcsname{\reviewed{\text{--}}}
\expandafter\def\csname GW230927_043729_GSTLALVIRGOSNR\endcsname{\reviewed{\text{--}}}
\expandafter\def\csname GW230927_153832_GSTLALVIRGOSNR\endcsname{\reviewed{\text{--}}}
\expandafter\def\csname GW230928_215827_GSTLALVIRGOSNR\endcsname{\reviewed{\text{--}}}
\expandafter\def\csname GW230930_110730_GSTLALVIRGOSNR\endcsname{\reviewed{\text{--}}}
\expandafter\def\csname GW231001_140220_GSTLALVIRGOSNR\endcsname{\reviewed{\text{--}}}
\expandafter\def\csname GW231002_143916_GSTLALVIRGOSNR\endcsname{\reviewed{\text{--}}}
\expandafter\def\csname GW231004_232346_GSTLALVIRGOSNR\endcsname{\reviewed{\text{--}}}
\expandafter\def\csname GW231005_021030_GSTLALVIRGOSNR\endcsname{\reviewed{\text{--}}}
\expandafter\def\csname GW231005_091549_GSTLALVIRGOSNR\endcsname{\reviewed{\text{--}}}
\expandafter\def\csname GW231005_144455_GSTLALVIRGOSNR\endcsname{\reviewed{\text{--}}}
\expandafter\def\csname GW231007_134720_GSTLALVIRGOSNR\endcsname{\reviewed{\text{--}}}
\expandafter\def\csname GW231008_142521_GSTLALVIRGOSNR\endcsname{\reviewed{\text{--}}}
\expandafter\def\csname GW231013_135504_GSTLALVIRGOSNR\endcsname{\reviewed{\text{--}}}
\expandafter\def\csname GW231014_040532_GSTLALVIRGOSNR\endcsname{\reviewed{\text{--}}}
\expandafter\def\csname GW231018_233037_GSTLALVIRGOSNR\endcsname{\reviewed{\text{--}}}
\expandafter\def\csname GW231020_142947_GSTLALVIRGOSNR\endcsname{\reviewed{\text{--}}}
\expandafter\def\csname GW231024_023603_GSTLALVIRGOSNR\endcsname{\reviewed{\text{--}}}
\expandafter\def\csname GW231025_142306_GSTLALVIRGOSNR\endcsname{\reviewed{\text{--}}}
\expandafter\def\csname GW231026_130704_GSTLALVIRGOSNR\endcsname{\reviewed{\text{--}}}
\expandafter\def\csname GW231028_153006_GSTLALVIRGOSNR\endcsname{\reviewed{\text{--}}}
\expandafter\def\csname GW231029_111508_GSTLALVIRGOSNR\endcsname{\reviewed{\text{--}}}
\expandafter\def\csname GW231102_052214_GSTLALVIRGOSNR\endcsname{\reviewed{\text{--}}}
\expandafter\def\csname GW231102_071736_GSTLALVIRGOSNR\endcsname{\reviewed{\text{--}}}
\expandafter\def\csname GW231102_232433_GSTLALVIRGOSNR\endcsname{\reviewed{\text{--}}}
\expandafter\def\csname GW231104_133418_GSTLALVIRGOSNR\endcsname{\reviewed{\text{--}}}
\expandafter\def\csname GW231108_125142_GSTLALVIRGOSNR\endcsname{\reviewed{\text{--}}}
\expandafter\def\csname GW231110_040320_GSTLALVIRGOSNR\endcsname{\reviewed{\text{--}}}
\expandafter\def\csname GW231113_062050_GSTLALVIRGOSNR\endcsname{\reviewed{\text{--}}}
\expandafter\def\csname GW231113_112825_GSTLALVIRGOSNR\endcsname{\reviewed{\text{--}}}
\expandafter\def\csname GW231113_122623_GSTLALVIRGOSNR\endcsname{\reviewed{\text{--}}}
\expandafter\def\csname GW231113_150041_GSTLALVIRGOSNR\endcsname{\reviewed{\text{--}}}
\expandafter\def\csname GW231113_200417_GSTLALVIRGOSNR\endcsname{\reviewed{\text{--}}}
\expandafter\def\csname GW231114_043211_GSTLALVIRGOSNR\endcsname{\reviewed{\text{--}}}
\expandafter\def\csname GW231118_005626_GSTLALVIRGOSNR\endcsname{\reviewed{\text{--}}}
\expandafter\def\csname GW231118_071402_GSTLALVIRGOSNR\endcsname{\reviewed{\text{--}}}
\expandafter\def\csname GW231118_090602_GSTLALVIRGOSNR\endcsname{\reviewed{\text{--}}}
\expandafter\def\csname GW231119_075248_GSTLALVIRGOSNR\endcsname{\reviewed{\text{--}}}
\expandafter\def\csname GW231120_022103_GSTLALVIRGOSNR\endcsname{\reviewed{\text{--}}}
\expandafter\def\csname GW231123_135430_GSTLALVIRGOSNR\endcsname{\reviewed{\text{--}}}
\expandafter\def\csname GW231126_010928_GSTLALVIRGOSNR\endcsname{\reviewed{\text{--}}}
\expandafter\def\csname GW231127_061546_GSTLALVIRGOSNR\endcsname{\reviewed{\text{--}}}
\expandafter\def\csname GW231127_165300_GSTLALVIRGOSNR\endcsname{\reviewed{\text{--}}}
\expandafter\def\csname GW231129_081745_GSTLALVIRGOSNR\endcsname{\reviewed{\text{--}}}
\expandafter\def\csname GW231204_090648_GSTLALVIRGOSNR\endcsname{\reviewed{\text{--}}}
\expandafter\def\csname GW231206_010629_GSTLALVIRGOSNR\endcsname{\reviewed{\text{--}}}
\expandafter\def\csname GW231206_233134_GSTLALVIRGOSNR\endcsname{\reviewed{\text{--}}}
\expandafter\def\csname GW231206_233901_GSTLALVIRGOSNR\endcsname{\reviewed{\text{--}}}
\expandafter\def\csname GW231213_111417_GSTLALVIRGOSNR\endcsname{\reviewed{\text{--}}}
\expandafter\def\csname GW231220_173406_GSTLALVIRGOSNR\endcsname{\reviewed{\text{--}}}
\expandafter\def\csname GW231221_135041_GSTLALVIRGOSNR\endcsname{\reviewed{\text{--}}}
\expandafter\def\csname GW231223_032836_GSTLALVIRGOSNR\endcsname{\reviewed{\text{--}}}
\expandafter\def\csname GW231223_075055_GSTLALVIRGOSNR\endcsname{\reviewed{\text{--}}}
\expandafter\def\csname GW231223_202619_GSTLALVIRGOSNR\endcsname{\reviewed{\text{--}}}
\expandafter\def\csname GW231224_024321_GSTLALVIRGOSNR\endcsname{\reviewed{\text{--}}}
\expandafter\def\csname GW231226_101520_GSTLALVIRGOSNR\endcsname{\reviewed{\text{--}}}
\expandafter\def\csname GW231230_170116_GSTLALVIRGOSNR\endcsname{\reviewed{\text{--}}}
\expandafter\def\csname GW231231_120147_GSTLALVIRGOSNR\endcsname{\reviewed{\text{--}}}
\expandafter\def\csname GW231231_154016_GSTLALVIRGOSNR\endcsname{\reviewed{\text{--}}}
\expandafter\def\csname GW240104_164932_GSTLALVIRGOSNR\endcsname{\reviewed{\text{--}}}
\expandafter\def\csname GW240105_151143_GSTLALVIRGOSNR\endcsname{\reviewed{\text{--}}}
\expandafter\def\csname GW240107_013215_GSTLALVIRGOSNR\endcsname{\reviewed{\text{--}}}
\expandafter\def\csname GW240109_050431_GSTLALVIRGOSNR\endcsname{\reviewed{\text{--}}}

\expandafter\def\csname GW230517_044807_GSTLALMEETSFARTHRESH\endcsname{\reviewed{\it }}
\expandafter\def\csname GW230518_125908_GSTLALMEETSFARTHRESH\endcsname{\reviewed{}}
\expandafter\def\csname GW230528_145129_GSTLALMEETSFARTHRESH\endcsname{\reviewed{\it }}
\expandafter\def\csname GW230529_181500_GSTLALMEETSFARTHRESH\endcsname{\reviewed{}}
\expandafter\def\csname GW230531_141100_GSTLALMEETSFARTHRESH\endcsname{\reviewed{}}
\expandafter\def\csname GW230601_224134_GSTLALMEETSFARTHRESH\endcsname{\reviewed{}}
\expandafter\def\csname GW230603_174756_GSTLALMEETSFARTHRESH\endcsname{\reviewed{}}
\expandafter\def\csname GW230605_065343_GSTLALMEETSFARTHRESH\endcsname{\reviewed{}}
\expandafter\def\csname GW230606_004305_GSTLALMEETSFARTHRESH\endcsname{\reviewed{}}
\expandafter\def\csname GW230606_024545_GSTLALMEETSFARTHRESH\endcsname{\reviewed{\it }}
\expandafter\def\csname GW230606_065320_GSTLALMEETSFARTHRESH\endcsname{\reviewed{\it }}
\expandafter\def\csname GW230608_205047_GSTLALMEETSFARTHRESH\endcsname{\reviewed{}}
\expandafter\def\csname GW230609_010824_GSTLALMEETSFARTHRESH\endcsname{\reviewed{\it }}
\expandafter\def\csname GW230609_064958_GSTLALMEETSFARTHRESH\endcsname{\reviewed{}}
\expandafter\def\csname GW230610_061439_GSTLALMEETSFARTHRESH\endcsname{\reviewed{\it }}
\expandafter\def\csname GW230615_160825_GSTLALMEETSFARTHRESH\endcsname{\reviewed{\it }}
\expandafter\def\csname GW230618_102550_GSTLALMEETSFARTHRESH\endcsname{\reviewed{\it }}
\expandafter\def\csname GW230624_113103_GSTLALMEETSFARTHRESH\endcsname{\reviewed{}}
\expandafter\def\csname GW230624_214944_GSTLALMEETSFARTHRESH\endcsname{\reviewed{\it }}
\expandafter\def\csname GW230625_211655_GSTLALMEETSFARTHRESH\endcsname{\reviewed{\it }}
\expandafter\def\csname GW230627_015337_GSTLALMEETSFARTHRESH\endcsname{\reviewed{}}
\expandafter\def\csname GW230628_231200_GSTLALMEETSFARTHRESH\endcsname{\reviewed{}}
\expandafter\def\csname GW230630_070659_GSTLALMEETSFARTHRESH\endcsname{\reviewed{}}
\expandafter\def\csname GW230630_125806_GSTLALMEETSFARTHRESH\endcsname{\reviewed{}}
\expandafter\def\csname GW230630_234532_GSTLALMEETSFARTHRESH\endcsname{\reviewed{}}
\expandafter\def\csname GW230702_162025_GSTLALMEETSFARTHRESH\endcsname{\reviewed{\it }}
\expandafter\def\csname GW230702_185453_GSTLALMEETSFARTHRESH\endcsname{\reviewed{}}
\expandafter\def\csname GW230704_021211_GSTLALMEETSFARTHRESH\endcsname{\reviewed{}}
\expandafter\def\csname GW230704_212616_GSTLALMEETSFARTHRESH\endcsname{\reviewed{\it }}
\expandafter\def\csname GW230706_104333_GSTLALMEETSFARTHRESH\endcsname{\reviewed{}}
\expandafter\def\csname GW230707_124047_GSTLALMEETSFARTHRESH\endcsname{\reviewed{}}
\expandafter\def\csname GW230708_053705_GSTLALMEETSFARTHRESH\endcsname{\reviewed{\it }}
\expandafter\def\csname GW230708_071859_GSTLALMEETSFARTHRESH\endcsname{\reviewed{\it }}
\expandafter\def\csname GW230708_230935_GSTLALMEETSFARTHRESH\endcsname{\reviewed{}}
\expandafter\def\csname GW230709_063445_GSTLALMEETSFARTHRESH\endcsname{\reviewed{\it }}
\expandafter\def\csname GW230709_122727_GSTLALMEETSFARTHRESH\endcsname{\reviewed{}}
\expandafter\def\csname GW230712_090405_GSTLALMEETSFARTHRESH\endcsname{\reviewed{\it }}
\expandafter\def\csname GW230717_102139_GSTLALMEETSFARTHRESH\endcsname{\reviewed{\it }}
\expandafter\def\csname GW230721_222634_GSTLALMEETSFARTHRESH\endcsname{\reviewed{}}
\expandafter\def\csname GW230723_084820_GSTLALMEETSFARTHRESH\endcsname{\reviewed{}}
\expandafter\def\csname GW230723_101834_GSTLALMEETSFARTHRESH\endcsname{\reviewed{}}
\expandafter\def\csname GW230726_002940_GSTLALMEETSFARTHRESH\endcsname{\reviewed{}}
\expandafter\def\csname GW230728_083628_GSTLALMEETSFARTHRESH\endcsname{\reviewed{\it }}
\expandafter\def\csname GW230729_082317_GSTLALMEETSFARTHRESH\endcsname{\reviewed{}}
\expandafter\def\csname GW230731_215307_GSTLALMEETSFARTHRESH\endcsname{\reviewed{}}
\expandafter\def\csname GW230803_033412_GSTLALMEETSFARTHRESH\endcsname{\reviewed{\it }}
\expandafter\def\csname GW230805_034249_GSTLALMEETSFARTHRESH\endcsname{\reviewed{}}
\expandafter\def\csname GW230806_204041_GSTLALMEETSFARTHRESH\endcsname{\reviewed{}}
\expandafter\def\csname GW230807_205045_GSTLALMEETSFARTHRESH\endcsname{\reviewed{\it }}
\expandafter\def\csname GW230811_032116_GSTLALMEETSFARTHRESH\endcsname{\reviewed{}}
\expandafter\def\csname GW230814_061920_GSTLALMEETSFARTHRESH\endcsname{\reviewed{}}
\expandafter\def\csname GW230814_230901_GSTLALMEETSFARTHRESH\endcsname{\reviewed{}}
\expandafter\def\csname GW230817_212349_GSTLALMEETSFARTHRESH\endcsname{\reviewed{\it }}
\expandafter\def\csname GW230819_171910_GSTLALMEETSFARTHRESH\endcsname{\reviewed{}}
\expandafter\def\csname GW230820_212515_GSTLALMEETSFARTHRESH\endcsname{\reviewed{}}
\expandafter\def\csname GW230822_230337_GSTLALMEETSFARTHRESH\endcsname{\reviewed{\it }}
\expandafter\def\csname GW230823_142524_GSTLALMEETSFARTHRESH\endcsname{\reviewed{}}
\expandafter\def\csname GW230824_033047_GSTLALMEETSFARTHRESH\endcsname{\reviewed{}}
\expandafter\def\csname GW230824_135331_GSTLALMEETSFARTHRESH\endcsname{\reviewed{}}
\expandafter\def\csname GW230825_041334_GSTLALMEETSFARTHRESH\endcsname{\reviewed{}}
\expandafter\def\csname GW230830_064744_GSTLALMEETSFARTHRESH\endcsname{\reviewed{\it }}
\expandafter\def\csname GW230831_015414_GSTLALMEETSFARTHRESH\endcsname{\reviewed{}}
\expandafter\def\csname GW230831_134621_GSTLALMEETSFARTHRESH\endcsname{\reviewed{\it }}
\expandafter\def\csname GW230902_122814_GSTLALMEETSFARTHRESH\endcsname{\reviewed{}}
\expandafter\def\csname GW230902_150325_GSTLALMEETSFARTHRESH\endcsname{\reviewed{\it }}
\expandafter\def\csname GW230902_172430_GSTLALMEETSFARTHRESH\endcsname{\reviewed{\it }}
\expandafter\def\csname GW230902_224555_GSTLALMEETSFARTHRESH\endcsname{\reviewed{\it }}
\expandafter\def\csname GW230904_051013_GSTLALMEETSFARTHRESH\endcsname{\reviewed{}}
\expandafter\def\csname GW230904_152545_GSTLALMEETSFARTHRESH\endcsname{\reviewed{}}
\expandafter\def\csname GW230911_195324_GSTLALMEETSFARTHRESH\endcsname{\reviewed{}}
\expandafter\def\csname GW230914_111401_GSTLALMEETSFARTHRESH\endcsname{\reviewed{}}
\expandafter\def\csname GW230919_215712_GSTLALMEETSFARTHRESH\endcsname{\reviewed{}}
\expandafter\def\csname GW230920_064709_GSTLALMEETSFARTHRESH\endcsname{\reviewed{\it }}
\expandafter\def\csname GW230920_071124_GSTLALMEETSFARTHRESH\endcsname{\reviewed{}}
\expandafter\def\csname GW230922_020344_GSTLALMEETSFARTHRESH\endcsname{\reviewed{}}
\expandafter\def\csname GW230922_040658_GSTLALMEETSFARTHRESH\endcsname{\reviewed{}}
\expandafter\def\csname GW230924_124453_GSTLALMEETSFARTHRESH\endcsname{\reviewed{}}
\expandafter\def\csname GW230925_143957_GSTLALMEETSFARTHRESH\endcsname{\reviewed{}}
\expandafter\def\csname GW230927_043729_GSTLALMEETSFARTHRESH\endcsname{\reviewed{}}
\expandafter\def\csname GW230927_153832_GSTLALMEETSFARTHRESH\endcsname{\reviewed{}}
\expandafter\def\csname GW230928_215827_GSTLALMEETSFARTHRESH\endcsname{\reviewed{}}
\expandafter\def\csname GW230930_110730_GSTLALMEETSFARTHRESH\endcsname{\reviewed{}}
\expandafter\def\csname GW231001_140220_GSTLALMEETSFARTHRESH\endcsname{\reviewed{}}
\expandafter\def\csname GW231002_143916_GSTLALMEETSFARTHRESH\endcsname{\reviewed{\it }}
\expandafter\def\csname GW231004_232346_GSTLALMEETSFARTHRESH\endcsname{\reviewed{\it }}
\expandafter\def\csname GW231005_021030_GSTLALMEETSFARTHRESH\endcsname{\reviewed{}}
\expandafter\def\csname GW231005_091549_GSTLALMEETSFARTHRESH\endcsname{\reviewed{}}
\expandafter\def\csname GW231005_144455_GSTLALMEETSFARTHRESH\endcsname{\reviewed{}}
\expandafter\def\csname GW231007_134720_GSTLALMEETSFARTHRESH\endcsname{\reviewed{\it }}
\expandafter\def\csname GW231008_142521_GSTLALMEETSFARTHRESH\endcsname{\reviewed{}}
\expandafter\def\csname GW231013_135504_GSTLALMEETSFARTHRESH\endcsname{\reviewed{}}
\expandafter\def\csname GW231014_040532_GSTLALMEETSFARTHRESH\endcsname{\reviewed{}}
\expandafter\def\csname GW231018_233037_GSTLALMEETSFARTHRESH\endcsname{\reviewed{\it }}
\expandafter\def\csname GW231020_142947_GSTLALMEETSFARTHRESH\endcsname{\reviewed{}}
\expandafter\def\csname GW231024_023603_GSTLALMEETSFARTHRESH\endcsname{\reviewed{\it }}
\expandafter\def\csname GW231025_142306_GSTLALMEETSFARTHRESH\endcsname{\reviewed{\it }}
\expandafter\def\csname GW231026_130704_GSTLALMEETSFARTHRESH\endcsname{\reviewed{\it }}
\expandafter\def\csname GW231028_153006_GSTLALMEETSFARTHRESH\endcsname{\reviewed{}}
\expandafter\def\csname GW231029_111508_GSTLALMEETSFARTHRESH\endcsname{\reviewed{}}
\expandafter\def\csname GW231102_052214_GSTLALMEETSFARTHRESH\endcsname{\reviewed{}}
\expandafter\def\csname GW231102_071736_GSTLALMEETSFARTHRESH\endcsname{\reviewed{}}
\expandafter\def\csname GW231102_232433_GSTLALMEETSFARTHRESH\endcsname{\reviewed{}}
\expandafter\def\csname GW231104_133418_GSTLALMEETSFARTHRESH\endcsname{\reviewed{}}
\expandafter\def\csname GW231108_125142_GSTLALMEETSFARTHRESH\endcsname{\reviewed{}}
\expandafter\def\csname GW231110_040320_GSTLALMEETSFARTHRESH\endcsname{\reviewed{}}
\expandafter\def\csname GW231113_062050_GSTLALMEETSFARTHRESH\endcsname{\reviewed{\it }}
\expandafter\def\csname GW231113_112825_GSTLALMEETSFARTHRESH\endcsname{\reviewed{\it }}
\expandafter\def\csname GW231113_122623_GSTLALMEETSFARTHRESH\endcsname{\reviewed{}}
\expandafter\def\csname GW231113_150041_GSTLALMEETSFARTHRESH\endcsname{\reviewed{\it }}
\expandafter\def\csname GW231113_200417_GSTLALMEETSFARTHRESH\endcsname{\reviewed{}}
\expandafter\def\csname GW231114_043211_GSTLALMEETSFARTHRESH\endcsname{\reviewed{}}
\expandafter\def\csname GW231118_005626_GSTLALMEETSFARTHRESH\endcsname{\reviewed{}}
\expandafter\def\csname GW231118_071402_GSTLALMEETSFARTHRESH\endcsname{\reviewed{}}
\expandafter\def\csname GW231118_090602_GSTLALMEETSFARTHRESH\endcsname{\reviewed{}}
\expandafter\def\csname GW231119_075248_GSTLALMEETSFARTHRESH\endcsname{\reviewed{}}
\expandafter\def\csname GW231120_022103_GSTLALMEETSFARTHRESH\endcsname{\reviewed{\it }}
\expandafter\def\csname GW231123_135430_GSTLALMEETSFARTHRESH\endcsname{\reviewed{}}
\expandafter\def\csname GW231126_010928_GSTLALMEETSFARTHRESH\endcsname{\reviewed{\it }}
\expandafter\def\csname GW231127_061546_GSTLALMEETSFARTHRESH\endcsname{\reviewed{\it }}
\expandafter\def\csname GW231127_165300_GSTLALMEETSFARTHRESH\endcsname{\reviewed{}}
\expandafter\def\csname GW231129_081745_GSTLALMEETSFARTHRESH\endcsname{\reviewed{}}
\expandafter\def\csname GW231204_090648_GSTLALMEETSFARTHRESH\endcsname{\reviewed{\it }}
\expandafter\def\csname GW231206_010629_GSTLALMEETSFARTHRESH\endcsname{\reviewed{\it }}
\expandafter\def\csname GW231206_233134_GSTLALMEETSFARTHRESH\endcsname{\reviewed{}}
\expandafter\def\csname GW231206_233901_GSTLALMEETSFARTHRESH\endcsname{\reviewed{}}
\expandafter\def\csname GW231213_111417_GSTLALMEETSFARTHRESH\endcsname{\reviewed{}}
\expandafter\def\csname GW231220_173406_GSTLALMEETSFARTHRESH\endcsname{\reviewed{\it }}
\expandafter\def\csname GW231221_135041_GSTLALMEETSFARTHRESH\endcsname{\reviewed{\it }}
\expandafter\def\csname GW231223_032836_GSTLALMEETSFARTHRESH\endcsname{\reviewed{}}
\expandafter\def\csname GW231223_075055_GSTLALMEETSFARTHRESH\endcsname{\reviewed{\it }}
\expandafter\def\csname GW231223_202619_GSTLALMEETSFARTHRESH\endcsname{\reviewed{\it }}
\expandafter\def\csname GW231224_024321_GSTLALMEETSFARTHRESH\endcsname{\reviewed{}}
\expandafter\def\csname GW231226_101520_GSTLALMEETSFARTHRESH\endcsname{\reviewed{}}
\expandafter\def\csname GW231230_170116_GSTLALMEETSFARTHRESH\endcsname{\reviewed{\it }}
\expandafter\def\csname GW231231_120147_GSTLALMEETSFARTHRESH\endcsname{\reviewed{\it }}
\expandafter\def\csname GW231231_154016_GSTLALMEETSFARTHRESH\endcsname{\reviewed{}}
\expandafter\def\csname GW240104_164932_GSTLALMEETSFARTHRESH\endcsname{\reviewed{}}
\expandafter\def\csname GW240105_151143_GSTLALMEETSFARTHRESH\endcsname{\reviewed{}}
\expandafter\def\csname GW240107_013215_GSTLALMEETSFARTHRESH\endcsname{\reviewed{}}
\expandafter\def\csname GW240109_050431_GSTLALMEETSFARTHRESH\endcsname{\reviewed{}}

\expandafter\def\csname GW230517_044807_MBTAFAR\endcsname{\reviewed{\text{--}}}
\expandafter\def\csname GW230518_125908_MBTAFAR\endcsname{\reviewed{\ensuremath{< \ensuremath{1.0 \times 10^{-5}}}}}
\expandafter\def\csname GW230528_145129_MBTAFAR\endcsname{\reviewed{\text{--}}}
\expandafter\def\csname GW230529_181500_MBTAFAR\endcsname{\reviewed{\ensuremath{2.2 \times 10^{-4}}}}
\expandafter\def\csname GW230531_141100_MBTAFAR\endcsname{\reviewed{\text{--}}}
\expandafter\def\csname GW230601_224134_MBTAFAR\endcsname{\reviewed{\ensuremath{0.0082}}}
\expandafter\def\csname GW230603_174756_MBTAFAR\endcsname{\reviewed{\ensuremath{210}}}
\expandafter\def\csname GW230605_065343_MBTAFAR\endcsname{\reviewed{\ensuremath{< \ensuremath{1.0 \times 10^{-5}}}}}
\expandafter\def\csname GW230606_004305_MBTAFAR\endcsname{\reviewed{\ensuremath{1.9}}}
\expandafter\def\csname GW230606_024545_MBTAFAR\endcsname{\reviewed{\text{--}}}
\expandafter\def\csname GW230606_065320_MBTAFAR\endcsname{\reviewed{\text{--}}}
\expandafter\def\csname GW230608_205047_MBTAFAR\endcsname{\reviewed{\ensuremath{0.27}}}
\expandafter\def\csname GW230609_010824_MBTAFAR\endcsname{\reviewed{\ensuremath{16}}}
\expandafter\def\csname GW230609_064958_MBTAFAR\endcsname{\reviewed{\ensuremath{3.6}}}
\expandafter\def\csname GW230610_061439_MBTAFAR\endcsname{\reviewed{\text{--}}}
\expandafter\def\csname GW230615_160825_MBTAFAR\endcsname{\reviewed{\text{--}}}
\expandafter\def\csname GW230618_102550_MBTAFAR\endcsname{\reviewed{\text{--}}}
\expandafter\def\csname GW230624_113103_MBTAFAR\endcsname{\reviewed{\ensuremath{0.018}}}
\expandafter\def\csname GW230624_214944_MBTAFAR\endcsname{\reviewed{\text{--}}}
\expandafter\def\csname GW230625_211655_MBTAFAR\endcsname{\reviewed{\ensuremath{280}}}
\expandafter\def\csname GW230627_015337_MBTAFAR\endcsname{\reviewed{\ensuremath{< \ensuremath{1.0 \times 10^{-5}}}}}
\expandafter\def\csname GW230628_231200_MBTAFAR\endcsname{\reviewed{\ensuremath{< \ensuremath{1.0 \times 10^{-5}}}}}
\expandafter\def\csname GW230630_070659_MBTAFAR\endcsname{\reviewed{\text{--}}}
\expandafter\def\csname GW230630_125806_MBTAFAR\endcsname{\reviewed{\ensuremath{1.3}}}
\expandafter\def\csname GW230630_234532_MBTAFAR\endcsname{\reviewed{\ensuremath{4.2 \times 10^{-4}}}}
\expandafter\def\csname GW230702_162025_MBTAFAR\endcsname{\reviewed{\ensuremath{6.5}}}
\expandafter\def\csname GW230702_185453_MBTAFAR\endcsname{\reviewed{\ensuremath{0.21}}}
\expandafter\def\csname GW230704_021211_MBTAFAR\endcsname{\reviewed{\ensuremath{2.7}}}
\expandafter\def\csname GW230704_212616_MBTAFAR\endcsname{\reviewed{\ensuremath{0.51}}}
\expandafter\def\csname GW230706_104333_MBTAFAR\endcsname{\reviewed{\text{--}}}
\expandafter\def\csname GW230707_124047_MBTAFAR\endcsname{\reviewed{\ensuremath{0.072}}}
\expandafter\def\csname GW230708_053705_MBTAFAR\endcsname{\reviewed{\ensuremath{54}}}
\expandafter\def\csname GW230708_071859_MBTAFAR\endcsname{\reviewed{\ensuremath{74}}}
\expandafter\def\csname GW230708_230935_MBTAFAR\endcsname{\reviewed{\ensuremath{0.26}}}
\expandafter\def\csname GW230709_063445_MBTAFAR\endcsname{\reviewed{\ensuremath{91}}}
\expandafter\def\csname GW230709_122727_MBTAFAR\endcsname{\reviewed{\ensuremath{12}}}
\expandafter\def\csname GW230712_090405_MBTAFAR\endcsname{\reviewed{\text{--}}}
\expandafter\def\csname GW230717_102139_MBTAFAR\endcsname{\reviewed{\ensuremath{67}}}
\expandafter\def\csname GW230721_222634_MBTAFAR\endcsname{\reviewed{\ensuremath{4.1}}}
\expandafter\def\csname GW230723_084820_MBTAFAR\endcsname{\reviewed{\text{--}}}
\expandafter\def\csname GW230723_101834_MBTAFAR\endcsname{\reviewed{\ensuremath{0.0034}}}
\expandafter\def\csname GW230726_002940_MBTAFAR\endcsname{\reviewed{\text{--}}}
\expandafter\def\csname GW230728_083628_MBTAFAR\endcsname{\reviewed{\text{--}}}
\expandafter\def\csname GW230729_082317_MBTAFAR\endcsname{\reviewed{\text{--}}}
\expandafter\def\csname GW230731_215307_MBTAFAR\endcsname{\reviewed{\ensuremath{< \ensuremath{1.0 \times 10^{-5}}}}}
\expandafter\def\csname GW230803_033412_MBTAFAR\endcsname{\reviewed{\ensuremath{19}}}
\expandafter\def\csname GW230805_034249_MBTAFAR\endcsname{\reviewed{\ensuremath{6.4}}}
\expandafter\def\csname GW230806_204041_MBTAFAR\endcsname{\reviewed{\ensuremath{0.20}}}
\expandafter\def\csname GW230807_205045_MBTAFAR\endcsname{\reviewed{\text{--}}}
\expandafter\def\csname GW230811_032116_MBTAFAR\endcsname{\reviewed{\ensuremath{8.6 \times 10^{-5}}}}
\expandafter\def\csname GW230814_061920_MBTAFAR\endcsname{\reviewed{\ensuremath{0.041}}}
\expandafter\def\csname GW230814_230901_MBTAFAR\endcsname{\reviewed{\text{--}}}
\expandafter\def\csname GW230817_212349_MBTAFAR\endcsname{\reviewed{\ensuremath{590}}}
\expandafter\def\csname GW230819_171910_MBTAFAR\endcsname{\reviewed{\text{--}}}
\expandafter\def\csname GW230820_212515_MBTAFAR\endcsname{\reviewed{\ensuremath{0.30}}}
\expandafter\def\csname GW230822_230337_MBTAFAR\endcsname{\reviewed{\ensuremath{85}}}
\expandafter\def\csname GW230823_142524_MBTAFAR\endcsname{\reviewed{\ensuremath{1.6}}}
\expandafter\def\csname GW230824_033047_MBTAFAR\endcsname{\reviewed{\ensuremath{0.017}}}
\expandafter\def\csname GW230824_135331_MBTAFAR\endcsname{\reviewed{\text{--}}}
\expandafter\def\csname GW230825_041334_MBTAFAR\endcsname{\reviewed{\ensuremath{1.8}}}
\expandafter\def\csname GW230830_064744_MBTAFAR\endcsname{\reviewed{\text{--}}}
\expandafter\def\csname GW230831_015414_MBTAFAR\endcsname{\reviewed{\ensuremath{1.4}}}
\expandafter\def\csname GW230831_134621_MBTAFAR\endcsname{\reviewed{\ensuremath{20}}}
\expandafter\def\csname GW230902_122814_MBTAFAR\endcsname{\reviewed{\ensuremath{2.0}}}
\expandafter\def\csname GW230902_150325_MBTAFAR\endcsname{\reviewed{\text{--}}}
\expandafter\def\csname GW230902_172430_MBTAFAR\endcsname{\reviewed{\ensuremath{98}}}
\expandafter\def\csname GW230902_224555_MBTAFAR\endcsname{\reviewed{\text{--}}}
\expandafter\def\csname GW230904_051013_MBTAFAR\endcsname{\reviewed{\ensuremath{4.3 \times 10^{-5}}}}
\expandafter\def\csname GW230904_152545_MBTAFAR\endcsname{\reviewed{\ensuremath{37}}}
\expandafter\def\csname GW230911_195324_MBTAFAR\endcsname{\reviewed{\text{--}}}
\expandafter\def\csname GW230914_111401_MBTAFAR\endcsname{\reviewed{\ensuremath{< \ensuremath{1.0 \times 10^{-5}}}}}
\expandafter\def\csname GW230919_215712_MBTAFAR\endcsname{\reviewed{\ensuremath{< \ensuremath{1.0 \times 10^{-5}}}}}
\expandafter\def\csname GW230920_064709_MBTAFAR\endcsname{\reviewed{\ensuremath{200}}}
\expandafter\def\csname GW230920_071124_MBTAFAR\endcsname{\reviewed{\ensuremath{0.11}}}
\expandafter\def\csname GW230922_020344_MBTAFAR\endcsname{\reviewed{\ensuremath{4.1 \times 10^{-5}}}}
\expandafter\def\csname GW230922_040658_MBTAFAR\endcsname{\reviewed{\ensuremath{3.0 \times 10^{-4}}}}
\expandafter\def\csname GW230924_124453_MBTAFAR\endcsname{\reviewed{\ensuremath{< \ensuremath{1.0 \times 10^{-5}}}}}
\expandafter\def\csname GW230925_143957_MBTAFAR\endcsname{\reviewed{\ensuremath{8.2}}}
\expandafter\def\csname GW230927_043729_MBTAFAR\endcsname{\reviewed{\ensuremath{8.6 \times 10^{-4}}}}
\expandafter\def\csname GW230927_153832_MBTAFAR\endcsname{\reviewed{\ensuremath{< \ensuremath{1.0 \times 10^{-5}}}}}
\expandafter\def\csname GW230928_215827_MBTAFAR\endcsname{\reviewed{\ensuremath{1.3}}}
\expandafter\def\csname GW230930_110730_MBTAFAR\endcsname{\reviewed{\ensuremath{1.1}}}
\expandafter\def\csname GW231001_140220_MBTAFAR\endcsname{\reviewed{\ensuremath{1.8 \times 10^{-4}}}}
\expandafter\def\csname GW231002_143916_MBTAFAR\endcsname{\reviewed{\ensuremath{1.0}}}
\expandafter\def\csname GW231004_232346_MBTAFAR\endcsname{\reviewed{\text{--}}}
\expandafter\def\csname GW231005_021030_MBTAFAR\endcsname{\reviewed{\ensuremath{0.019}}}
\expandafter\def\csname GW231005_091549_MBTAFAR\endcsname{\reviewed{\ensuremath{2.6}}}
\expandafter\def\csname GW231005_144455_MBTAFAR\endcsname{\reviewed{\text{--}}}
\expandafter\def\csname GW231007_134720_MBTAFAR\endcsname{\reviewed{\text{--}}}
\expandafter\def\csname GW231008_142521_MBTAFAR\endcsname{\reviewed{\ensuremath{1.6}}}
\expandafter\def\csname GW231013_135504_MBTAFAR\endcsname{\reviewed{\text{--}}}
\expandafter\def\csname GW231014_040532_MBTAFAR\endcsname{\reviewed{\ensuremath{1.2}}}
\expandafter\def\csname GW231018_233037_MBTAFAR\endcsname{\reviewed{\ensuremath{0.68}}}
\expandafter\def\csname GW231020_142947_MBTAFAR\endcsname{\reviewed{\ensuremath{< \ensuremath{1.0 \times 10^{-5}}}}}
\expandafter\def\csname GW231024_023603_MBTAFAR\endcsname{\reviewed{\text{--}}}
\expandafter\def\csname GW231025_142306_MBTAFAR\endcsname{\reviewed{\text{--}}}
\expandafter\def\csname GW231026_130704_MBTAFAR\endcsname{\reviewed{\ensuremath{340}}}
\expandafter\def\csname GW231028_153006_MBTAFAR\endcsname{\reviewed{\ensuremath{< \ensuremath{1.0 \times 10^{-5}}}}}
\expandafter\def\csname GW231029_111508_MBTAFAR\endcsname{\reviewed{\text{--}}}
\expandafter\def\csname GW231102_052214_MBTAFAR\endcsname{\reviewed{\ensuremath{4.0}}}
\expandafter\def\csname GW231102_071736_MBTAFAR\endcsname{\reviewed{\ensuremath{< \ensuremath{1.0 \times 10^{-5}}}}}
\expandafter\def\csname GW231102_232433_MBTAFAR\endcsname{\reviewed{\ensuremath{2.5}}}
\expandafter\def\csname GW231104_133418_MBTAFAR\endcsname{\reviewed{\ensuremath{< \ensuremath{1.0 \times 10^{-5}}}}}
\expandafter\def\csname GW231108_125142_MBTAFAR\endcsname{\reviewed{\ensuremath{7.5 \times 10^{-5}}}}
\expandafter\def\csname GW231110_040320_MBTAFAR\endcsname{\reviewed{\ensuremath{8.7 \times 10^{-4}}}}
\expandafter\def\csname GW231113_062050_MBTAFAR\endcsname{\reviewed{\ensuremath{100}}}
\expandafter\def\csname GW231113_112825_MBTAFAR\endcsname{\reviewed{\text{--}}}
\expandafter\def\csname GW231113_122623_MBTAFAR\endcsname{\reviewed{\ensuremath{38}}}
\expandafter\def\csname GW231113_150041_MBTAFAR\endcsname{\reviewed{\ensuremath{130}}}
\expandafter\def\csname GW231113_200417_MBTAFAR\endcsname{\reviewed{\ensuremath{3.8 \times 10^{-5}}}}
\expandafter\def\csname GW231114_043211_MBTAFAR\endcsname{\reviewed{\ensuremath{2.0 \times 10^{-4}}}}
\expandafter\def\csname GW231118_005626_MBTAFAR\endcsname{\reviewed{\ensuremath{< \ensuremath{1.0 \times 10^{-5}}}}}
\expandafter\def\csname GW231118_071402_MBTAFAR\endcsname{\reviewed{\ensuremath{0.50}}}
\expandafter\def\csname GW231118_090602_MBTAFAR\endcsname{\reviewed{\ensuremath{< \ensuremath{1.0 \times 10^{-5}}}}}
\expandafter\def\csname GW231119_075248_MBTAFAR\endcsname{\reviewed{\ensuremath{1.9}}}
\expandafter\def\csname GW231120_022103_MBTAFAR\endcsname{\reviewed{\ensuremath{12}}}
\expandafter\def\csname GW231123_135430_MBTAFAR\endcsname{\reviewed{\ensuremath{0.016}}}
\expandafter\def\csname GW231126_010928_MBTAFAR\endcsname{\reviewed{\ensuremath{4.2}}}
\expandafter\def\csname GW231127_061546_MBTAFAR\endcsname{\reviewed{\ensuremath{38}}}
\expandafter\def\csname GW231127_165300_MBTAFAR\endcsname{\reviewed{\ensuremath{0.24}}}
\expandafter\def\csname GW231129_081745_MBTAFAR\endcsname{\reviewed{\ensuremath{2.3}}}
\expandafter\def\csname GW231204_090648_MBTAFAR\endcsname{\reviewed{\text{--}}}
\expandafter\def\csname GW231206_010629_MBTAFAR\endcsname{\reviewed{\ensuremath{6.9}}}
\expandafter\def\csname GW231206_233134_MBTAFAR\endcsname{\reviewed{\ensuremath{0.074}}}
\expandafter\def\csname GW231206_233901_MBTAFAR\endcsname{\reviewed{\ensuremath{< \ensuremath{1.0 \times 10^{-5}}}}}
\expandafter\def\csname GW231213_111417_MBTAFAR\endcsname{\reviewed{\ensuremath{0.029}}}
\expandafter\def\csname GW231220_173406_MBTAFAR\endcsname{\reviewed{\text{--}}}
\expandafter\def\csname GW231221_135041_MBTAFAR\endcsname{\reviewed{\ensuremath{520}}}
\expandafter\def\csname GW231223_032836_MBTAFAR\endcsname{\reviewed{\ensuremath{13}}}
\expandafter\def\csname GW231223_075055_MBTAFAR\endcsname{\reviewed{\ensuremath{1.6}}}
\expandafter\def\csname GW231223_202619_MBTAFAR\endcsname{\reviewed{\text{--}}}
\expandafter\def\csname GW231224_024321_MBTAFAR\endcsname{\reviewed{\ensuremath{< \ensuremath{1.0 \times 10^{-5}}}}}
\expandafter\def\csname GW231226_101520_MBTAFAR\endcsname{\reviewed{\ensuremath{< \ensuremath{1.0 \times 10^{-5}}}}}
\expandafter\def\csname GW231230_170116_MBTAFAR\endcsname{\reviewed{\text{--}}}
\expandafter\def\csname GW231231_120147_MBTAFAR\endcsname{\reviewed{\ensuremath{150}}}
\expandafter\def\csname GW231231_154016_MBTAFAR\endcsname{\reviewed{\text{--}}}
\expandafter\def\csname GW240104_164932_MBTAFAR\endcsname{\reviewed{\text{--}}}
\expandafter\def\csname GW240105_151143_MBTAFAR\endcsname{\reviewed{\text{--}}}
\expandafter\def\csname GW240107_013215_MBTAFAR\endcsname{\reviewed{\ensuremath{0.24}}}
\expandafter\def\csname GW240109_050431_MBTAFAR\endcsname{\reviewed{\text{--}}}

\expandafter\def\csname GW230517_044807_MBTAIFAR\endcsname{\reviewed{\text{--}}}
\expandafter\def\csname GW230518_125908_MBTAIFAR\endcsname{\reviewed{\ensuremath{1.0 \times 10^{5}}}}
\expandafter\def\csname GW230528_145129_MBTAIFAR\endcsname{\reviewed{\text{--}}}
\expandafter\def\csname GW230529_181500_MBTAIFAR\endcsname{\reviewed{\ensuremath{4.6 \times 10^{3}}}}
\expandafter\def\csname GW230531_141100_MBTAIFAR\endcsname{\reviewed{\text{--}}}
\expandafter\def\csname GW230601_224134_MBTAIFAR\endcsname{\reviewed{\ensuremath{120}}}
\expandafter\def\csname GW230603_174756_MBTAIFAR\endcsname{\reviewed{\ensuremath{0.0049}}}
\expandafter\def\csname GW230605_065343_MBTAIFAR\endcsname{\reviewed{\ensuremath{1.0 \times 10^{5}}}}
\expandafter\def\csname GW230606_004305_MBTAIFAR\endcsname{\reviewed{\ensuremath{0.52}}}
\expandafter\def\csname GW230606_024545_MBTAIFAR\endcsname{\reviewed{\text{--}}}
\expandafter\def\csname GW230606_065320_MBTAIFAR\endcsname{\reviewed{\text{--}}}
\expandafter\def\csname GW230608_205047_MBTAIFAR\endcsname{\reviewed{\ensuremath{3.7}}}
\expandafter\def\csname GW230609_010824_MBTAIFAR\endcsname{\reviewed{\ensuremath{0.064}}}
\expandafter\def\csname GW230609_064958_MBTAIFAR\endcsname{\reviewed{\ensuremath{0.28}}}
\expandafter\def\csname GW230610_061439_MBTAIFAR\endcsname{\reviewed{\text{--}}}
\expandafter\def\csname GW230615_160825_MBTAIFAR\endcsname{\reviewed{\text{--}}}
\expandafter\def\csname GW230618_102550_MBTAIFAR\endcsname{\reviewed{\text{--}}}
\expandafter\def\csname GW230624_113103_MBTAIFAR\endcsname{\reviewed{\ensuremath{57}}}
\expandafter\def\csname GW230624_214944_MBTAIFAR\endcsname{\reviewed{\text{--}}}
\expandafter\def\csname GW230625_211655_MBTAIFAR\endcsname{\reviewed{\ensuremath{0.0036}}}
\expandafter\def\csname GW230627_015337_MBTAIFAR\endcsname{\reviewed{\ensuremath{1.0 \times 10^{5}}}}
\expandafter\def\csname GW230628_231200_MBTAIFAR\endcsname{\reviewed{\ensuremath{1.0 \times 10^{5}}}}
\expandafter\def\csname GW230630_070659_MBTAIFAR\endcsname{\reviewed{\text{--}}}
\expandafter\def\csname GW230630_125806_MBTAIFAR\endcsname{\reviewed{\ensuremath{0.78}}}
\expandafter\def\csname GW230630_234532_MBTAIFAR\endcsname{\reviewed{\ensuremath{2.4 \times 10^{3}}}}
\expandafter\def\csname GW230702_162025_MBTAIFAR\endcsname{\reviewed{\ensuremath{0.15}}}
\expandafter\def\csname GW230702_185453_MBTAIFAR\endcsname{\reviewed{\ensuremath{4.7}}}
\expandafter\def\csname GW230704_021211_MBTAIFAR\endcsname{\reviewed{\ensuremath{0.38}}}
\expandafter\def\csname GW230704_212616_MBTAIFAR\endcsname{\reviewed{\ensuremath{1.9}}}
\expandafter\def\csname GW230706_104333_MBTAIFAR\endcsname{\reviewed{\text{--}}}
\expandafter\def\csname GW230707_124047_MBTAIFAR\endcsname{\reviewed{\ensuremath{14}}}
\expandafter\def\csname GW230708_053705_MBTAIFAR\endcsname{\reviewed{\ensuremath{0.019}}}
\expandafter\def\csname GW230708_071859_MBTAIFAR\endcsname{\reviewed{\ensuremath{0.014}}}
\expandafter\def\csname GW230708_230935_MBTAIFAR\endcsname{\reviewed{\ensuremath{3.9}}}
\expandafter\def\csname GW230709_063445_MBTAIFAR\endcsname{\reviewed{\ensuremath{0.011}}}
\expandafter\def\csname GW230709_122727_MBTAIFAR\endcsname{\reviewed{\ensuremath{0.086}}}
\expandafter\def\csname GW230712_090405_MBTAIFAR\endcsname{\reviewed{\text{--}}}
\expandafter\def\csname GW230717_102139_MBTAIFAR\endcsname{\reviewed{\ensuremath{0.015}}}
\expandafter\def\csname GW230721_222634_MBTAIFAR\endcsname{\reviewed{\ensuremath{0.25}}}
\expandafter\def\csname GW230723_084820_MBTAIFAR\endcsname{\reviewed{\text{--}}}
\expandafter\def\csname GW230723_101834_MBTAIFAR\endcsname{\reviewed{\ensuremath{290}}}
\expandafter\def\csname GW230726_002940_MBTAIFAR\endcsname{\reviewed{\text{--}}}
\expandafter\def\csname GW230728_083628_MBTAIFAR\endcsname{\reviewed{\text{--}}}
\expandafter\def\csname GW230729_082317_MBTAIFAR\endcsname{\reviewed{\text{--}}}
\expandafter\def\csname GW230731_215307_MBTAIFAR\endcsname{\reviewed{\ensuremath{1.0 \times 10^{5}}}}
\expandafter\def\csname GW230803_033412_MBTAIFAR\endcsname{\reviewed{\ensuremath{0.053}}}
\expandafter\def\csname GW230805_034249_MBTAIFAR\endcsname{\reviewed{\ensuremath{0.16}}}
\expandafter\def\csname GW230806_204041_MBTAIFAR\endcsname{\reviewed{\ensuremath{4.9}}}
\expandafter\def\csname GW230807_205045_MBTAIFAR\endcsname{\reviewed{\text{--}}}
\expandafter\def\csname GW230811_032116_MBTAIFAR\endcsname{\reviewed{\ensuremath{1.2 \times 10^{4}}}}
\expandafter\def\csname GW230814_061920_MBTAIFAR\endcsname{\reviewed{\ensuremath{24}}}
\expandafter\def\csname GW230814_230901_MBTAIFAR\endcsname{\reviewed{\text{--}}}
\expandafter\def\csname GW230817_212349_MBTAIFAR\endcsname{\reviewed{\ensuremath{0.0017}}}
\expandafter\def\csname GW230819_171910_MBTAIFAR\endcsname{\reviewed{\text{--}}}
\expandafter\def\csname GW230820_212515_MBTAIFAR\endcsname{\reviewed{\ensuremath{3.4}}}
\expandafter\def\csname GW230822_230337_MBTAIFAR\endcsname{\reviewed{\ensuremath{0.012}}}
\expandafter\def\csname GW230823_142524_MBTAIFAR\endcsname{\reviewed{\ensuremath{0.63}}}
\expandafter\def\csname GW230824_033047_MBTAIFAR\endcsname{\reviewed{\ensuremath{58}}}
\expandafter\def\csname GW230824_135331_MBTAIFAR\endcsname{\reviewed{\text{--}}}
\expandafter\def\csname GW230825_041334_MBTAIFAR\endcsname{\reviewed{\ensuremath{0.54}}}
\expandafter\def\csname GW230830_064744_MBTAIFAR\endcsname{\reviewed{\text{--}}}
\expandafter\def\csname GW230831_015414_MBTAIFAR\endcsname{\reviewed{\ensuremath{0.71}}}
\expandafter\def\csname GW230831_134621_MBTAIFAR\endcsname{\reviewed{\ensuremath{0.051}}}
\expandafter\def\csname GW230902_122814_MBTAIFAR\endcsname{\reviewed{\ensuremath{0.51}}}
\expandafter\def\csname GW230902_150325_MBTAIFAR\endcsname{\reviewed{\text{--}}}
\expandafter\def\csname GW230902_172430_MBTAIFAR\endcsname{\reviewed{\ensuremath{0.010}}}
\expandafter\def\csname GW230902_224555_MBTAIFAR\endcsname{\reviewed{\text{--}}}
\expandafter\def\csname GW230904_051013_MBTAIFAR\endcsname{\reviewed{\ensuremath{2.3 \times 10^{4}}}}
\expandafter\def\csname GW230904_152545_MBTAIFAR\endcsname{\reviewed{\ensuremath{0.027}}}
\expandafter\def\csname GW230911_195324_MBTAIFAR\endcsname{\reviewed{\text{--}}}
\expandafter\def\csname GW230914_111401_MBTAIFAR\endcsname{\reviewed{\ensuremath{1.0 \times 10^{5}}}}
\expandafter\def\csname GW230919_215712_MBTAIFAR\endcsname{\reviewed{\ensuremath{1.0 \times 10^{5}}}}
\expandafter\def\csname GW230920_064709_MBTAIFAR\endcsname{\reviewed{\ensuremath{0.0050}}}
\expandafter\def\csname GW230920_071124_MBTAIFAR\endcsname{\reviewed{\ensuremath{9.1}}}
\expandafter\def\csname GW230922_020344_MBTAIFAR\endcsname{\reviewed{\ensuremath{2.4 \times 10^{4}}}}
\expandafter\def\csname GW230922_040658_MBTAIFAR\endcsname{\reviewed{\ensuremath{3.4 \times 10^{3}}}}
\expandafter\def\csname GW230924_124453_MBTAIFAR\endcsname{\reviewed{\ensuremath{1.0 \times 10^{5}}}}
\expandafter\def\csname GW230925_143957_MBTAIFAR\endcsname{\reviewed{\ensuremath{0.12}}}
\expandafter\def\csname GW230927_043729_MBTAIFAR\endcsname{\reviewed{\ensuremath{1.2 \times 10^{3}}}}
\expandafter\def\csname GW230927_153832_MBTAIFAR\endcsname{\reviewed{\ensuremath{1.0 \times 10^{5}}}}
\expandafter\def\csname GW230928_215827_MBTAIFAR\endcsname{\reviewed{\ensuremath{0.79}}}
\expandafter\def\csname GW230930_110730_MBTAIFAR\endcsname{\reviewed{\ensuremath{0.88}}}
\expandafter\def\csname GW231001_140220_MBTAIFAR\endcsname{\reviewed{\ensuremath{5.7 \times 10^{3}}}}
\expandafter\def\csname GW231002_143916_MBTAIFAR\endcsname{\reviewed{\ensuremath{0.97}}}
\expandafter\def\csname GW231004_232346_MBTAIFAR\endcsname{\reviewed{\text{--}}}
\expandafter\def\csname GW231005_021030_MBTAIFAR\endcsname{\reviewed{\ensuremath{54}}}
\expandafter\def\csname GW231005_091549_MBTAIFAR\endcsname{\reviewed{\ensuremath{0.39}}}
\expandafter\def\csname GW231005_144455_MBTAIFAR\endcsname{\reviewed{\text{--}}}
\expandafter\def\csname GW231007_134720_MBTAIFAR\endcsname{\reviewed{\text{--}}}
\expandafter\def\csname GW231008_142521_MBTAIFAR\endcsname{\reviewed{\ensuremath{0.64}}}
\expandafter\def\csname GW231013_135504_MBTAIFAR\endcsname{\reviewed{\text{--}}}
\expandafter\def\csname GW231014_040532_MBTAIFAR\endcsname{\reviewed{\ensuremath{0.82}}}
\expandafter\def\csname GW231018_233037_MBTAIFAR\endcsname{\reviewed{\ensuremath{1.5}}}
\expandafter\def\csname GW231020_142947_MBTAIFAR\endcsname{\reviewed{\ensuremath{1.0 \times 10^{5}}}}
\expandafter\def\csname GW231024_023603_MBTAIFAR\endcsname{\reviewed{\text{--}}}
\expandafter\def\csname GW231025_142306_MBTAIFAR\endcsname{\reviewed{\text{--}}}
\expandafter\def\csname GW231026_130704_MBTAIFAR\endcsname{\reviewed{\ensuremath{0.0029}}}
\expandafter\def\csname GW231028_153006_MBTAIFAR\endcsname{\reviewed{\ensuremath{1.0 \times 10^{5}}}}
\expandafter\def\csname GW231029_111508_MBTAIFAR\endcsname{\reviewed{\text{--}}}
\expandafter\def\csname GW231102_052214_MBTAIFAR\endcsname{\reviewed{\ensuremath{0.25}}}
\expandafter\def\csname GW231102_071736_MBTAIFAR\endcsname{\reviewed{\ensuremath{1.0 \times 10^{5}}}}
\expandafter\def\csname GW231102_232433_MBTAIFAR\endcsname{\reviewed{\ensuremath{0.41}}}
\expandafter\def\csname GW231104_133418_MBTAIFAR\endcsname{\reviewed{\ensuremath{1.0 \times 10^{5}}}}
\expandafter\def\csname GW231108_125142_MBTAIFAR\endcsname{\reviewed{\ensuremath{1.3 \times 10^{4}}}}
\expandafter\def\csname GW231110_040320_MBTAIFAR\endcsname{\reviewed{\ensuremath{1.1 \times 10^{3}}}}
\expandafter\def\csname GW231113_062050_MBTAIFAR\endcsname{\reviewed{\ensuremath{0.0095}}}
\expandafter\def\csname GW231113_112825_MBTAIFAR\endcsname{\reviewed{\text{--}}}
\expandafter\def\csname GW231113_122623_MBTAIFAR\endcsname{\reviewed{\ensuremath{0.027}}}
\expandafter\def\csname GW231113_150041_MBTAIFAR\endcsname{\reviewed{\ensuremath{0.0075}}}
\expandafter\def\csname GW231113_200417_MBTAIFAR\endcsname{\reviewed{\ensuremath{2.7 \times 10^{4}}}}
\expandafter\def\csname GW231114_043211_MBTAIFAR\endcsname{\reviewed{\ensuremath{5.1 \times 10^{3}}}}
\expandafter\def\csname GW231118_005626_MBTAIFAR\endcsname{\reviewed{\ensuremath{1.0 \times 10^{5}}}}
\expandafter\def\csname GW231118_071402_MBTAIFAR\endcsname{\reviewed{\ensuremath{2.0}}}
\expandafter\def\csname GW231118_090602_MBTAIFAR\endcsname{\reviewed{\ensuremath{1.0 \times 10^{5}}}}
\expandafter\def\csname GW231119_075248_MBTAIFAR\endcsname{\reviewed{\ensuremath{0.53}}}
\expandafter\def\csname GW231120_022103_MBTAIFAR\endcsname{\reviewed{\ensuremath{0.086}}}
\expandafter\def\csname GW231123_135430_MBTAIFAR\endcsname{\reviewed{\ensuremath{64}}}
\expandafter\def\csname GW231126_010928_MBTAIFAR\endcsname{\reviewed{\ensuremath{0.24}}}
\expandafter\def\csname GW231127_061546_MBTAIFAR\endcsname{\reviewed{\ensuremath{0.027}}}
\expandafter\def\csname GW231127_165300_MBTAIFAR\endcsname{\reviewed{\ensuremath{4.3}}}
\expandafter\def\csname GW231129_081745_MBTAIFAR\endcsname{\reviewed{\ensuremath{0.43}}}
\expandafter\def\csname GW231204_090648_MBTAIFAR\endcsname{\reviewed{\text{--}}}
\expandafter\def\csname GW231206_010629_MBTAIFAR\endcsname{\reviewed{\ensuremath{0.14}}}
\expandafter\def\csname GW231206_233134_MBTAIFAR\endcsname{\reviewed{\ensuremath{14}}}
\expandafter\def\csname GW231206_233901_MBTAIFAR\endcsname{\reviewed{\ensuremath{1.0 \times 10^{5}}}}
\expandafter\def\csname GW231213_111417_MBTAIFAR\endcsname{\reviewed{\ensuremath{34}}}
\expandafter\def\csname GW231220_173406_MBTAIFAR\endcsname{\reviewed{\text{--}}}
\expandafter\def\csname GW231221_135041_MBTAIFAR\endcsname{\reviewed{\ensuremath{0.0019}}}
\expandafter\def\csname GW231223_032836_MBTAIFAR\endcsname{\reviewed{\ensuremath{0.078}}}
\expandafter\def\csname GW231223_075055_MBTAIFAR\endcsname{\reviewed{\ensuremath{0.63}}}
\expandafter\def\csname GW231223_202619_MBTAIFAR\endcsname{\reviewed{\text{--}}}
\expandafter\def\csname GW231224_024321_MBTAIFAR\endcsname{\reviewed{\ensuremath{1.0 \times 10^{5}}}}
\expandafter\def\csname GW231226_101520_MBTAIFAR\endcsname{\reviewed{\ensuremath{1.0 \times 10^{5}}}}
\expandafter\def\csname GW231230_170116_MBTAIFAR\endcsname{\reviewed{\text{--}}}
\expandafter\def\csname GW231231_120147_MBTAIFAR\endcsname{\reviewed{\ensuremath{0.0065}}}
\expandafter\def\csname GW231231_154016_MBTAIFAR\endcsname{\reviewed{\text{--}}}
\expandafter\def\csname GW240104_164932_MBTAIFAR\endcsname{\reviewed{\text{--}}}
\expandafter\def\csname GW240105_151143_MBTAIFAR\endcsname{\reviewed{\text{--}}}
\expandafter\def\csname GW240107_013215_MBTAIFAR\endcsname{\reviewed{\ensuremath{4.2}}}
\expandafter\def\csname GW240109_050431_MBTAIFAR\endcsname{\reviewed{\text{--}}}

\expandafter\def\csname GW230517_044807_MBTASNR\endcsname{\reviewed{\text{--}}}
\expandafter\def\csname GW230518_125908_MBTASNR\endcsname{\reviewed{\ensuremath{14.1}}}
\expandafter\def\csname GW230528_145129_MBTASNR\endcsname{\reviewed{\text{--}}}
\expandafter\def\csname GW230529_181500_MBTASNR\endcsname{\reviewed{\ensuremath{11.4}}}
\expandafter\def\csname GW230531_141100_MBTASNR\endcsname{\reviewed{\text{--}}}
\expandafter\def\csname GW230601_224134_MBTASNR\endcsname{\reviewed{\ensuremath{12.4}}}
\expandafter\def\csname GW230603_174756_MBTASNR\endcsname{\reviewed{\ensuremath{8.0}}}
\expandafter\def\csname GW230605_065343_MBTASNR\endcsname{\reviewed{\ensuremath{11.1}}}
\expandafter\def\csname GW230606_004305_MBTASNR\endcsname{\reviewed{\ensuremath{10.9}}}
\expandafter\def\csname GW230606_024545_MBTASNR\endcsname{\reviewed{\text{--}}}
\expandafter\def\csname GW230606_065320_MBTASNR\endcsname{\reviewed{\text{--}}}
\expandafter\def\csname GW230608_205047_MBTASNR\endcsname{\reviewed{\ensuremath{10.2}}}
\expandafter\def\csname GW230609_010824_MBTASNR\endcsname{\reviewed{\ensuremath{7.9}}}
\expandafter\def\csname GW230609_064958_MBTASNR\endcsname{\reviewed{\ensuremath{10.5}}}
\expandafter\def\csname GW230610_061439_MBTASNR\endcsname{\reviewed{\text{--}}}
\expandafter\def\csname GW230615_160825_MBTASNR\endcsname{\reviewed{\text{--}}}
\expandafter\def\csname GW230618_102550_MBTASNR\endcsname{\reviewed{\text{--}}}
\expandafter\def\csname GW230624_113103_MBTASNR\endcsname{\reviewed{\ensuremath{10.3}}}
\expandafter\def\csname GW230624_214944_MBTASNR\endcsname{\reviewed{\text{--}}}
\expandafter\def\csname GW230625_211655_MBTASNR\endcsname{\reviewed{\ensuremath{8.1}}}
\expandafter\def\csname GW230627_015337_MBTASNR\endcsname{\reviewed{\ensuremath{28.4}}}
\expandafter\def\csname GW230628_231200_MBTASNR\endcsname{\reviewed{\ensuremath{15.9}}}
\expandafter\def\csname GW230630_070659_MBTASNR\endcsname{\reviewed{\text{--}}}
\expandafter\def\csname GW230630_125806_MBTASNR\endcsname{\reviewed{\ensuremath{8.2}}}
\expandafter\def\csname GW230630_234532_MBTASNR\endcsname{\reviewed{\ensuremath{9.9}}}
\expandafter\def\csname GW230702_162025_MBTASNR\endcsname{\reviewed{\ensuremath{9.2}}}
\expandafter\def\csname GW230702_185453_MBTASNR\endcsname{\reviewed{\ensuremath{9.9}}}
\expandafter\def\csname GW230704_021211_MBTASNR\endcsname{\reviewed{\ensuremath{9.2}}}
\expandafter\def\csname GW230704_212616_MBTASNR\endcsname{\reviewed{\ensuremath{8.7}}}
\expandafter\def\csname GW230706_104333_MBTASNR\endcsname{\reviewed{\text{--}}}
\expandafter\def\csname GW230707_124047_MBTASNR\endcsname{\reviewed{\ensuremath{10.3}}}
\expandafter\def\csname GW230708_053705_MBTASNR\endcsname{\reviewed{\ensuremath{8.9}}}
\expandafter\def\csname GW230708_071859_MBTASNR\endcsname{\reviewed{\ensuremath{7.8}}}
\expandafter\def\csname GW230708_230935_MBTASNR\endcsname{\reviewed{\ensuremath{9.7}}}
\expandafter\def\csname GW230709_063445_MBTASNR\endcsname{\reviewed{\ensuremath{7.3}}}
\expandafter\def\csname GW230709_122727_MBTASNR\endcsname{\reviewed{\ensuremath{10.1}}}
\expandafter\def\csname GW230712_090405_MBTASNR\endcsname{\reviewed{\text{--}}}
\expandafter\def\csname GW230717_102139_MBTASNR\endcsname{\reviewed{\ensuremath{8.2}}}
\expandafter\def\csname GW230721_222634_MBTASNR\endcsname{\reviewed{\ensuremath{7.6}}}
\expandafter\def\csname GW230723_084820_MBTASNR\endcsname{\reviewed{\text{--}}}
\expandafter\def\csname GW230723_101834_MBTASNR\endcsname{\reviewed{\ensuremath{10.0}}}
\expandafter\def\csname GW230726_002940_MBTASNR\endcsname{\reviewed{\text{--}}}
\expandafter\def\csname GW230728_083628_MBTASNR\endcsname{\reviewed{\text{--}}}
\expandafter\def\csname GW230729_082317_MBTASNR\endcsname{\reviewed{\text{--}}}
\expandafter\def\csname GW230731_215307_MBTASNR\endcsname{\reviewed{\ensuremath{11.9}}}
\expandafter\def\csname GW230803_033412_MBTASNR\endcsname{\reviewed{\ensuremath{8.6}}}
\expandafter\def\csname GW230805_034249_MBTASNR\endcsname{\reviewed{\ensuremath{9.4}}}
\expandafter\def\csname GW230806_204041_MBTASNR\endcsname{\reviewed{\ensuremath{9.4}}}
\expandafter\def\csname GW230807_205045_MBTASNR\endcsname{\reviewed{\text{--}}}
\expandafter\def\csname GW230811_032116_MBTASNR\endcsname{\reviewed{\ensuremath{13.3}}}
\expandafter\def\csname GW230814_061920_MBTASNR\endcsname{\reviewed{\ensuremath{10.0}}}
\expandafter\def\csname GW230814_230901_MBTASNR\endcsname{\reviewed{\text{--}}}
\expandafter\def\csname GW230817_212349_MBTASNR\endcsname{\reviewed{\ensuremath{7.4}}}
\expandafter\def\csname GW230819_171910_MBTASNR\endcsname{\reviewed{\text{--}}}
\expandafter\def\csname GW230820_212515_MBTASNR\endcsname{\reviewed{\ensuremath{9.3}}}
\expandafter\def\csname GW230822_230337_MBTASNR\endcsname{\reviewed{\ensuremath{7.5}}}
\expandafter\def\csname GW230823_142524_MBTASNR\endcsname{\reviewed{\ensuremath{8.8}}}
\expandafter\def\csname GW230824_033047_MBTASNR\endcsname{\reviewed{\ensuremath{10.6}}}
\expandafter\def\csname GW230824_135331_MBTASNR\endcsname{\reviewed{\text{--}}}
\expandafter\def\csname GW230825_041334_MBTASNR\endcsname{\reviewed{\ensuremath{8.5}}}
\expandafter\def\csname GW230830_064744_MBTASNR\endcsname{\reviewed{\text{--}}}
\expandafter\def\csname GW230831_015414_MBTASNR\endcsname{\reviewed{\ensuremath{8.6}}}
\expandafter\def\csname GW230831_134621_MBTASNR\endcsname{\reviewed{\ensuremath{8.8}}}
\expandafter\def\csname GW230902_122814_MBTASNR\endcsname{\reviewed{\ensuremath{8.1}}}
\expandafter\def\csname GW230902_150325_MBTASNR\endcsname{\reviewed{\text{--}}}
\expandafter\def\csname GW230902_172430_MBTASNR\endcsname{\reviewed{\ensuremath{8.4}}}
\expandafter\def\csname GW230902_224555_MBTASNR\endcsname{\reviewed{\text{--}}}
\expandafter\def\csname GW230904_051013_MBTASNR\endcsname{\reviewed{\ensuremath{10.4}}}
\expandafter\def\csname GW230904_152545_MBTASNR\endcsname{\reviewed{\ensuremath{9.2}}}
\expandafter\def\csname GW230911_195324_MBTASNR\endcsname{\reviewed{\text{--}}}
\expandafter\def\csname GW230914_111401_MBTASNR\endcsname{\reviewed{\ensuremath{16.6}}}
\expandafter\def\csname GW230919_215712_MBTASNR\endcsname{\reviewed{\ensuremath{16.1}}}
\expandafter\def\csname GW230920_064709_MBTASNR\endcsname{\reviewed{\ensuremath{9.2}}}
\expandafter\def\csname GW230920_071124_MBTASNR\endcsname{\reviewed{\ensuremath{10.2}}}
\expandafter\def\csname GW230922_020344_MBTASNR\endcsname{\reviewed{\ensuremath{12.2}}}
\expandafter\def\csname GW230922_040658_MBTASNR\endcsname{\reviewed{\ensuremath{11.6}}}
\expandafter\def\csname GW230924_124453_MBTASNR\endcsname{\reviewed{\ensuremath{13.3}}}
\expandafter\def\csname GW230925_143957_MBTASNR\endcsname{\reviewed{\ensuremath{7.4}}}
\expandafter\def\csname GW230927_043729_MBTASNR\endcsname{\reviewed{\ensuremath{11.1}}}
\expandafter\def\csname GW230927_153832_MBTASNR\endcsname{\reviewed{\ensuremath{20.2}}}
\expandafter\def\csname GW230928_215827_MBTASNR\endcsname{\reviewed{\ensuremath{9.3}}}
\expandafter\def\csname GW230930_110730_MBTASNR\endcsname{\reviewed{\ensuremath{8.6}}}
\expandafter\def\csname GW231001_140220_MBTASNR\endcsname{\reviewed{\ensuremath{10.6}}}
\expandafter\def\csname GW231002_143916_MBTASNR\endcsname{\reviewed{\ensuremath{9.4}}}
\expandafter\def\csname GW231004_232346_MBTASNR\endcsname{\reviewed{\text{--}}}
\expandafter\def\csname GW231005_021030_MBTASNR\endcsname{\reviewed{\ensuremath{9.7}}}
\expandafter\def\csname GW231005_091549_MBTASNR\endcsname{\reviewed{\ensuremath{8.6}}}
\expandafter\def\csname GW231005_144455_MBTASNR\endcsname{\reviewed{\text{--}}}
\expandafter\def\csname GW231007_134720_MBTASNR\endcsname{\reviewed{\text{--}}}
\expandafter\def\csname GW231008_142521_MBTASNR\endcsname{\reviewed{\ensuremath{9.1}}}
\expandafter\def\csname GW231013_135504_MBTASNR\endcsname{\reviewed{\text{--}}}
\expandafter\def\csname GW231014_040532_MBTASNR\endcsname{\reviewed{\ensuremath{8.8}}}
\expandafter\def\csname GW231018_233037_MBTASNR\endcsname{\reviewed{\ensuremath{9.1}}}
\expandafter\def\csname GW231020_142947_MBTASNR\endcsname{\reviewed{\ensuremath{12.0}}}
\expandafter\def\csname GW231024_023603_MBTASNR\endcsname{\reviewed{\text{--}}}
\expandafter\def\csname GW231025_142306_MBTASNR\endcsname{\reviewed{\text{--}}}
\expandafter\def\csname GW231026_130704_MBTASNR\endcsname{\reviewed{\ensuremath{8.3}}}
\expandafter\def\csname GW231028_153006_MBTASNR\endcsname{\reviewed{\ensuremath{21.9}}}
\expandafter\def\csname GW231029_111508_MBTASNR\endcsname{\reviewed{\text{--}}}
\expandafter\def\csname GW231102_052214_MBTASNR\endcsname{\reviewed{\ensuremath{7.9}}}
\expandafter\def\csname GW231102_071736_MBTASNR\endcsname{\reviewed{\ensuremath{14.8}}}
\expandafter\def\csname GW231102_232433_MBTASNR\endcsname{\reviewed{\ensuremath{7.6}}}
\expandafter\def\csname GW231104_133418_MBTASNR\endcsname{\reviewed{\ensuremath{11.4}}}
\expandafter\def\csname GW231108_125142_MBTASNR\endcsname{\reviewed{\ensuremath{12.5}}}
\expandafter\def\csname GW231110_040320_MBTASNR\endcsname{\reviewed{\ensuremath{11.5}}}
\expandafter\def\csname GW231113_062050_MBTASNR\endcsname{\reviewed{\ensuremath{8.5}}}
\expandafter\def\csname GW231113_112825_MBTASNR\endcsname{\reviewed{\text{--}}}
\expandafter\def\csname GW231113_122623_MBTASNR\endcsname{\reviewed{\ensuremath{8.6}}}
\expandafter\def\csname GW231113_150041_MBTASNR\endcsname{\reviewed{\ensuremath{8.0}}}
\expandafter\def\csname GW231113_200417_MBTASNR\endcsname{\reviewed{\ensuremath{10.1}}}
\expandafter\def\csname GW231114_043211_MBTASNR\endcsname{\reviewed{\ensuremath{9.9}}}
\expandafter\def\csname GW231118_005626_MBTASNR\endcsname{\reviewed{\ensuremath{10.7}}}
\expandafter\def\csname GW231118_071402_MBTASNR\endcsname{\reviewed{\ensuremath{9.2}}}
\expandafter\def\csname GW231118_090602_MBTASNR\endcsname{\reviewed{\ensuremath{11.0}}}
\expandafter\def\csname GW231119_075248_MBTASNR\endcsname{\reviewed{\ensuremath{8.0}}}
\expandafter\def\csname GW231120_022103_MBTASNR\endcsname{\reviewed{\ensuremath{10.0}}}
\expandafter\def\csname GW231123_135430_MBTASNR\endcsname{\reviewed{\ensuremath{19.0}}}
\expandafter\def\csname GW231126_010928_MBTASNR\endcsname{\reviewed{\ensuremath{8.4}}}
\expandafter\def\csname GW231127_061546_MBTASNR\endcsname{\reviewed{\ensuremath{8.0}}}
\expandafter\def\csname GW231127_165300_MBTASNR\endcsname{\reviewed{\ensuremath{9.5}}}
\expandafter\def\csname GW231129_081745_MBTASNR\endcsname{\reviewed{\ensuremath{8.4}}}
\expandafter\def\csname GW231204_090648_MBTASNR\endcsname{\reviewed{\text{--}}}
\expandafter\def\csname GW231206_010629_MBTASNR\endcsname{\reviewed{\ensuremath{8.2}}}
\expandafter\def\csname GW231206_233134_MBTASNR\endcsname{\reviewed{\ensuremath{11.7}}}
\expandafter\def\csname GW231206_233901_MBTASNR\endcsname{\reviewed{\ensuremath{21.4}}}
\expandafter\def\csname GW231213_111417_MBTASNR\endcsname{\reviewed{\ensuremath{10.4}}}
\expandafter\def\csname GW231220_173406_MBTASNR\endcsname{\reviewed{\text{--}}}
\expandafter\def\csname GW231221_135041_MBTASNR\endcsname{\reviewed{\ensuremath{8.1}}}
\expandafter\def\csname GW231223_032836_MBTASNR\endcsname{\reviewed{\ensuremath{9.1}}}
\expandafter\def\csname GW231223_075055_MBTASNR\endcsname{\reviewed{\ensuremath{9.4}}}
\expandafter\def\csname GW231223_202619_MBTASNR\endcsname{\reviewed{\text{--}}}
\expandafter\def\csname GW231224_024321_MBTASNR\endcsname{\reviewed{\ensuremath{14.0}}}
\expandafter\def\csname GW231226_101520_MBTASNR\endcsname{\reviewed{\ensuremath{33.6}}}
\expandafter\def\csname GW231230_170116_MBTASNR\endcsname{\reviewed{\text{--}}}
\expandafter\def\csname GW231231_120147_MBTASNR\endcsname{\reviewed{\ensuremath{8.6}}}
\expandafter\def\csname GW231231_154016_MBTASNR\endcsname{\reviewed{\text{--}}}
\expandafter\def\csname GW240104_164932_MBTASNR\endcsname{\reviewed{\text{--}}}
\expandafter\def\csname GW240105_151143_MBTASNR\endcsname{\reviewed{\text{--}}}
\expandafter\def\csname GW240107_013215_MBTASNR\endcsname{\reviewed{\ensuremath{9.6}}}
\expandafter\def\csname GW240109_050431_MBTASNR\endcsname{\reviewed{\text{--}}}

\expandafter\def\csname GW230517_044807_MBTALIVINGSTONSNR\endcsname{\reviewed{\text{--}}}
\expandafter\def\csname GW230518_125908_MBTALIVINGSTONSNR\endcsname{\reviewed{\ensuremath{9.4}}}
\expandafter\def\csname GW230528_145129_MBTALIVINGSTONSNR\endcsname{\reviewed{\text{--}}}
\expandafter\def\csname GW230529_181500_MBTALIVINGSTONSNR\endcsname{\reviewed{\ensuremath{11.4}}}
\expandafter\def\csname GW230531_141100_MBTALIVINGSTONSNR\endcsname{\reviewed{\text{--}}}
\expandafter\def\csname GW230601_224134_MBTALIVINGSTONSNR\endcsname{\reviewed{\ensuremath{9.1}}}
\expandafter\def\csname GW230603_174756_MBTALIVINGSTONSNR\endcsname{\reviewed{\ensuremath{5.5}}}
\expandafter\def\csname GW230605_065343_MBTALIVINGSTONSNR\endcsname{\reviewed{\ensuremath{8.8}}}
\expandafter\def\csname GW230606_004305_MBTALIVINGSTONSNR\endcsname{\reviewed{\ensuremath{5.7}}}
\expandafter\def\csname GW230606_024545_MBTALIVINGSTONSNR\endcsname{\reviewed{\text{--}}}
\expandafter\def\csname GW230606_065320_MBTALIVINGSTONSNR\endcsname{\reviewed{\text{--}}}
\expandafter\def\csname GW230608_205047_MBTALIVINGSTONSNR\endcsname{\reviewed{\ensuremath{5.9}}}
\expandafter\def\csname GW230609_010824_MBTALIVINGSTONSNR\endcsname{\reviewed{\ensuremath{6.3}}}
\expandafter\def\csname GW230609_064958_MBTALIVINGSTONSNR\endcsname{\reviewed{\ensuremath{8.7}}}
\expandafter\def\csname GW230610_061439_MBTALIVINGSTONSNR\endcsname{\reviewed{\text{--}}}
\expandafter\def\csname GW230615_160825_MBTALIVINGSTONSNR\endcsname{\reviewed{\text{--}}}
\expandafter\def\csname GW230618_102550_MBTALIVINGSTONSNR\endcsname{\reviewed{\text{--}}}
\expandafter\def\csname GW230624_113103_MBTALIVINGSTONSNR\endcsname{\reviewed{\ensuremath{6.4}}}
\expandafter\def\csname GW230624_214944_MBTALIVINGSTONSNR\endcsname{\reviewed{\text{--}}}
\expandafter\def\csname GW230625_211655_MBTALIVINGSTONSNR\endcsname{\reviewed{\ensuremath{5.6}}}
\expandafter\def\csname GW230627_015337_MBTALIVINGSTONSNR\endcsname{\reviewed{\ensuremath{18.3}}}
\expandafter\def\csname GW230628_231200_MBTALIVINGSTONSNR\endcsname{\reviewed{\ensuremath{9.8}}}
\expandafter\def\csname GW230630_070659_MBTALIVINGSTONSNR\endcsname{\reviewed{\text{--}}}
\expandafter\def\csname GW230630_125806_MBTALIVINGSTONSNR\endcsname{\reviewed{\ensuremath{6.5}}}
\expandafter\def\csname GW230630_234532_MBTALIVINGSTONSNR\endcsname{\reviewed{\ensuremath{6.7}}}
\expandafter\def\csname GW230702_162025_MBTALIVINGSTONSNR\endcsname{\reviewed{\ensuremath{7.6}}}
\expandafter\def\csname GW230702_185453_MBTALIVINGSTONSNR\endcsname{\reviewed{\ensuremath{7.9}}}
\expandafter\def\csname GW230704_021211_MBTALIVINGSTONSNR\endcsname{\reviewed{\ensuremath{7.8}}}
\expandafter\def\csname GW230704_212616_MBTALIVINGSTONSNR\endcsname{\reviewed{\ensuremath{7.3}}}
\expandafter\def\csname GW230706_104333_MBTALIVINGSTONSNR\endcsname{\reviewed{\text{--}}}
\expandafter\def\csname GW230707_124047_MBTALIVINGSTONSNR\endcsname{\reviewed{\ensuremath{8.6}}}
\expandafter\def\csname GW230708_053705_MBTALIVINGSTONSNR\endcsname{\reviewed{\ensuremath{5.3}}}
\expandafter\def\csname GW230708_071859_MBTALIVINGSTONSNR\endcsname{\reviewed{\ensuremath{5.4}}}
\expandafter\def\csname GW230708_230935_MBTALIVINGSTONSNR\endcsname{\reviewed{\ensuremath{6.0}}}
\expandafter\def\csname GW230709_063445_MBTALIVINGSTONSNR\endcsname{\reviewed{\ensuremath{5.6}}}
\expandafter\def\csname GW230709_122727_MBTALIVINGSTONSNR\endcsname{\reviewed{\ensuremath{7.0}}}
\expandafter\def\csname GW230712_090405_MBTALIVINGSTONSNR\endcsname{\reviewed{\text{--}}}
\expandafter\def\csname GW230717_102139_MBTALIVINGSTONSNR\endcsname{\reviewed{\ensuremath{6.5}}}
\expandafter\def\csname GW230721_222634_MBTALIVINGSTONSNR\endcsname{\reviewed{\ensuremath{5.7}}}
\expandafter\def\csname GW230723_084820_MBTALIVINGSTONSNR\endcsname{\reviewed{\text{--}}}
\expandafter\def\csname GW230723_101834_MBTALIVINGSTONSNR\endcsname{\reviewed{\ensuremath{6.7}}}
\expandafter\def\csname GW230726_002940_MBTALIVINGSTONSNR\endcsname{\reviewed{\text{--}}}
\expandafter\def\csname GW230728_083628_MBTALIVINGSTONSNR\endcsname{\reviewed{\text{--}}}
\expandafter\def\csname GW230729_082317_MBTALIVINGSTONSNR\endcsname{\reviewed{\text{--}}}
\expandafter\def\csname GW230731_215307_MBTALIVINGSTONSNR\endcsname{\reviewed{\ensuremath{8.9}}}
\expandafter\def\csname GW230803_033412_MBTALIVINGSTONSNR\endcsname{\reviewed{\ensuremath{5.6}}}
\expandafter\def\csname GW230805_034249_MBTALIVINGSTONSNR\endcsname{\reviewed{\ensuremath{7.0}}}
\expandafter\def\csname GW230806_204041_MBTALIVINGSTONSNR\endcsname{\reviewed{\ensuremath{6.0}}}
\expandafter\def\csname GW230807_205045_MBTALIVINGSTONSNR\endcsname{\reviewed{\text{--}}}
\expandafter\def\csname GW230811_032116_MBTALIVINGSTONSNR\endcsname{\reviewed{\ensuremath{11.4}}}
\expandafter\def\csname GW230814_061920_MBTALIVINGSTONSNR\endcsname{\reviewed{\ensuremath{6.2}}}
\expandafter\def\csname GW230814_230901_MBTALIVINGSTONSNR\endcsname{\reviewed{\text{--}}}
\expandafter\def\csname GW230817_212349_MBTALIVINGSTONSNR\endcsname{\reviewed{\ensuremath{4.9}}}
\expandafter\def\csname GW230819_171910_MBTALIVINGSTONSNR\endcsname{\reviewed{\text{--}}}
\expandafter\def\csname GW230820_212515_MBTALIVINGSTONSNR\endcsname{\reviewed{\ensuremath{5.3}}}
\expandafter\def\csname GW230822_230337_MBTALIVINGSTONSNR\endcsname{\reviewed{\ensuremath{6.0}}}
\expandafter\def\csname GW230823_142524_MBTALIVINGSTONSNR\endcsname{\reviewed{\ensuremath{4.5}}}
\expandafter\def\csname GW230824_033047_MBTALIVINGSTONSNR\endcsname{\reviewed{\ensuremath{8.1}}}
\expandafter\def\csname GW230824_135331_MBTALIVINGSTONSNR\endcsname{\reviewed{\text{--}}}
\expandafter\def\csname GW230825_041334_MBTALIVINGSTONSNR\endcsname{\reviewed{\ensuremath{5.1}}}
\expandafter\def\csname GW230830_064744_MBTALIVINGSTONSNR\endcsname{\reviewed{\text{--}}}
\expandafter\def\csname GW230831_015414_MBTALIVINGSTONSNR\endcsname{\reviewed{\ensuremath{5.4}}}
\expandafter\def\csname GW230831_134621_MBTALIVINGSTONSNR\endcsname{\reviewed{\ensuremath{6.7}}}
\expandafter\def\csname GW230902_122814_MBTALIVINGSTONSNR\endcsname{\reviewed{\ensuremath{6.6}}}
\expandafter\def\csname GW230902_150325_MBTALIVINGSTONSNR\endcsname{\reviewed{\text{--}}}
\expandafter\def\csname GW230902_172430_MBTALIVINGSTONSNR\endcsname{\reviewed{\ensuremath{5.9}}}
\expandafter\def\csname GW230902_224555_MBTALIVINGSTONSNR\endcsname{\reviewed{\text{--}}}
\expandafter\def\csname GW230904_051013_MBTALIVINGSTONSNR\endcsname{\reviewed{\ensuremath{8.5}}}
\expandafter\def\csname GW230904_152545_MBTALIVINGSTONSNR\endcsname{\reviewed{\ensuremath{7.1}}}
\expandafter\def\csname GW230911_195324_MBTALIVINGSTONSNR\endcsname{\reviewed{\text{--}}}
\expandafter\def\csname GW230914_111401_MBTALIVINGSTONSNR\endcsname{\reviewed{\ensuremath{12.9}}}
\expandafter\def\csname GW230919_215712_MBTALIVINGSTONSNR\endcsname{\reviewed{\ensuremath{11.4}}}
\expandafter\def\csname GW230920_064709_MBTALIVINGSTONSNR\endcsname{\reviewed{\ensuremath{5.3}}}
\expandafter\def\csname GW230920_071124_MBTALIVINGSTONSNR\endcsname{\reviewed{\ensuremath{7.2}}}
\expandafter\def\csname GW230922_020344_MBTALIVINGSTONSNR\endcsname{\reviewed{\ensuremath{10.3}}}
\expandafter\def\csname GW230922_040658_MBTALIVINGSTONSNR\endcsname{\reviewed{\ensuremath{8.7}}}
\expandafter\def\csname GW230924_124453_MBTALIVINGSTONSNR\endcsname{\reviewed{\ensuremath{9.1}}}
\expandafter\def\csname GW230925_143957_MBTALIVINGSTONSNR\endcsname{\reviewed{\ensuremath{5.4}}}
\expandafter\def\csname GW230927_043729_MBTALIVINGSTONSNR\endcsname{\reviewed{\ensuremath{6.8}}}
\expandafter\def\csname GW230927_153832_MBTALIVINGSTONSNR\endcsname{\reviewed{\ensuremath{16.2}}}
\expandafter\def\csname GW230928_215827_MBTALIVINGSTONSNR\endcsname{\reviewed{\ensuremath{6.3}}}
\expandafter\def\csname GW230930_110730_MBTALIVINGSTONSNR\endcsname{\reviewed{\ensuremath{6.1}}}
\expandafter\def\csname GW231001_140220_MBTALIVINGSTONSNR\endcsname{\reviewed{\ensuremath{7.4}}}
\expandafter\def\csname GW231002_143916_MBTALIVINGSTONSNR\endcsname{\reviewed{\ensuremath{8.1}}}
\expandafter\def\csname GW231004_232346_MBTALIVINGSTONSNR\endcsname{\reviewed{\text{--}}}
\expandafter\def\csname GW231005_021030_MBTALIVINGSTONSNR\endcsname{\reviewed{\ensuremath{7.2}}}
\expandafter\def\csname GW231005_091549_MBTALIVINGSTONSNR\endcsname{\reviewed{\ensuremath{6.1}}}
\expandafter\def\csname GW231005_144455_MBTALIVINGSTONSNR\endcsname{\reviewed{\text{--}}}
\expandafter\def\csname GW231007_134720_MBTALIVINGSTONSNR\endcsname{\reviewed{\text{--}}}
\expandafter\def\csname GW231008_142521_MBTALIVINGSTONSNR\endcsname{\reviewed{\ensuremath{6.6}}}
\expandafter\def\csname GW231013_135504_MBTALIVINGSTONSNR\endcsname{\reviewed{\text{--}}}
\expandafter\def\csname GW231014_040532_MBTALIVINGSTONSNR\endcsname{\reviewed{\ensuremath{6.2}}}
\expandafter\def\csname GW231018_233037_MBTALIVINGSTONSNR\endcsname{\reviewed{\ensuremath{7.4}}}
\expandafter\def\csname GW231020_142947_MBTALIVINGSTONSNR\endcsname{\reviewed{\ensuremath{6.3}}}
\expandafter\def\csname GW231024_023603_MBTALIVINGSTONSNR\endcsname{\reviewed{\text{--}}}
\expandafter\def\csname GW231025_142306_MBTALIVINGSTONSNR\endcsname{\reviewed{\text{--}}}
\expandafter\def\csname GW231026_130704_MBTALIVINGSTONSNR\endcsname{\reviewed{\ensuremath{5.6}}}
\expandafter\def\csname GW231028_153006_MBTALIVINGSTONSNR\endcsname{\reviewed{\ensuremath{18.0}}}
\expandafter\def\csname GW231029_111508_MBTALIVINGSTONSNR\endcsname{\reviewed{\text{--}}}
\expandafter\def\csname GW231102_052214_MBTALIVINGSTONSNR\endcsname{\reviewed{\ensuremath{5.2}}}
\expandafter\def\csname GW231102_071736_MBTALIVINGSTONSNR\endcsname{\reviewed{\ensuremath{10.6}}}
\expandafter\def\csname GW231102_232433_MBTALIVINGSTONSNR\endcsname{\reviewed{\ensuremath{5.6}}}
\expandafter\def\csname GW231104_133418_MBTALIVINGSTONSNR\endcsname{\reviewed{\ensuremath{8.4}}}
\expandafter\def\csname GW231108_125142_MBTALIVINGSTONSNR\endcsname{\reviewed{\ensuremath{9.3}}}
\expandafter\def\csname GW231110_040320_MBTALIVINGSTONSNR\endcsname{\reviewed{\ensuremath{9.3}}}
\expandafter\def\csname GW231113_062050_MBTALIVINGSTONSNR\endcsname{\reviewed{\ensuremath{6.2}}}
\expandafter\def\csname GW231113_112825_MBTALIVINGSTONSNR\endcsname{\reviewed{\text{--}}}
\expandafter\def\csname GW231113_122623_MBTALIVINGSTONSNR\endcsname{\reviewed{\ensuremath{6.6}}}
\expandafter\def\csname GW231113_150041_MBTALIVINGSTONSNR\endcsname{\reviewed{\ensuremath{4.8}}}
\expandafter\def\csname GW231113_200417_MBTALIVINGSTONSNR\endcsname{\reviewed{\ensuremath{6.2}}}
\expandafter\def\csname GW231114_043211_MBTALIVINGSTONSNR\endcsname{\reviewed{\ensuremath{6.5}}}
\expandafter\def\csname GW231118_005626_MBTALIVINGSTONSNR\endcsname{\reviewed{\ensuremath{7.4}}}
\expandafter\def\csname GW231118_071402_MBTALIVINGSTONSNR\endcsname{\reviewed{\ensuremath{6.2}}}
\expandafter\def\csname GW231118_090602_MBTALIVINGSTONSNR\endcsname{\reviewed{\ensuremath{7.8}}}
\expandafter\def\csname GW231119_075248_MBTALIVINGSTONSNR\endcsname{\reviewed{\ensuremath{6.0}}}
\expandafter\def\csname GW231120_022103_MBTALIVINGSTONSNR\endcsname{\reviewed{\ensuremath{7.8}}}
\expandafter\def\csname GW231123_135430_MBTALIVINGSTONSNR\endcsname{\reviewed{\ensuremath{15.5}}}
\expandafter\def\csname GW231126_010928_MBTALIVINGSTONSNR\endcsname{\reviewed{\ensuremath{5.4}}}
\expandafter\def\csname GW231127_061546_MBTALIVINGSTONSNR\endcsname{\reviewed{\ensuremath{5.1}}}
\expandafter\def\csname GW231127_165300_MBTALIVINGSTONSNR\endcsname{\reviewed{\ensuremath{5.4}}}
\expandafter\def\csname GW231129_081745_MBTALIVINGSTONSNR\endcsname{\reviewed{\ensuremath{5.2}}}
\expandafter\def\csname GW231204_090648_MBTALIVINGSTONSNR\endcsname{\reviewed{\text{--}}}
\expandafter\def\csname GW231206_010629_MBTALIVINGSTONSNR\endcsname{\reviewed{\ensuremath{5.3}}}
\expandafter\def\csname GW231206_233134_MBTALIVINGSTONSNR\endcsname{\reviewed{\ensuremath{9.7}}}
\expandafter\def\csname GW231206_233901_MBTALIVINGSTONSNR\endcsname{\reviewed{\ensuremath{17.8}}}
\expandafter\def\csname GW231213_111417_MBTALIVINGSTONSNR\endcsname{\reviewed{\ensuremath{8.1}}}
\expandafter\def\csname GW231220_173406_MBTALIVINGSTONSNR\endcsname{\reviewed{\text{--}}}
\expandafter\def\csname GW231221_135041_MBTALIVINGSTONSNR\endcsname{\reviewed{\ensuremath{4.9}}}
\expandafter\def\csname GW231223_032836_MBTALIVINGSTONSNR\endcsname{\reviewed{\ensuremath{6.4}}}
\expandafter\def\csname GW231223_075055_MBTALIVINGSTONSNR\endcsname{\reviewed{\ensuremath{6.2}}}
\expandafter\def\csname GW231223_202619_MBTALIVINGSTONSNR\endcsname{\reviewed{\text{--}}}
\expandafter\def\csname GW231224_024321_MBTALIVINGSTONSNR\endcsname{\reviewed{\ensuremath{11.0}}}
\expandafter\def\csname GW231226_101520_MBTALIVINGSTONSNR\endcsname{\reviewed{\ensuremath{20.8}}}
\expandafter\def\csname GW231230_170116_MBTALIVINGSTONSNR\endcsname{\reviewed{\text{--}}}
\expandafter\def\csname GW231231_120147_MBTALIVINGSTONSNR\endcsname{\reviewed{\ensuremath{5.5}}}
\expandafter\def\csname GW231231_154016_MBTALIVINGSTONSNR\endcsname{\reviewed{\text{--}}}
\expandafter\def\csname GW240104_164932_MBTALIVINGSTONSNR\endcsname{\reviewed{\text{--}}}
\expandafter\def\csname GW240105_151143_MBTALIVINGSTONSNR\endcsname{\reviewed{\text{--}}}
\expandafter\def\csname GW240107_013215_MBTALIVINGSTONSNR\endcsname{\reviewed{\ensuremath{5.3}}}
\expandafter\def\csname GW240109_050431_MBTALIVINGSTONSNR\endcsname{\reviewed{\text{--}}}

\expandafter\def\csname GW230517_044807_MBTAHANFORDSNR\endcsname{\reviewed{\text{--}}}
\expandafter\def\csname GW230518_125908_MBTAHANFORDSNR\endcsname{\reviewed{\ensuremath{10.6}}}
\expandafter\def\csname GW230528_145129_MBTAHANFORDSNR\endcsname{\reviewed{\text{--}}}
\expandafter\def\csname GW230529_181500_MBTAHANFORDSNR\endcsname{\reviewed{\text{--}}}
\expandafter\def\csname GW230531_141100_MBTAHANFORDSNR\endcsname{\reviewed{\text{--}}}
\expandafter\def\csname GW230601_224134_MBTAHANFORDSNR\endcsname{\reviewed{\ensuremath{8.4}}}
\expandafter\def\csname GW230603_174756_MBTAHANFORDSNR\endcsname{\reviewed{\ensuremath{5.9}}}
\expandafter\def\csname GW230605_065343_MBTAHANFORDSNR\endcsname{\reviewed{\ensuremath{6.7}}}
\expandafter\def\csname GW230606_004305_MBTAHANFORDSNR\endcsname{\reviewed{\ensuremath{9.3}}}
\expandafter\def\csname GW230606_024545_MBTAHANFORDSNR\endcsname{\reviewed{\text{--}}}
\expandafter\def\csname GW230606_065320_MBTAHANFORDSNR\endcsname{\reviewed{\text{--}}}
\expandafter\def\csname GW230608_205047_MBTAHANFORDSNR\endcsname{\reviewed{\ensuremath{8.3}}}
\expandafter\def\csname GW230609_010824_MBTAHANFORDSNR\endcsname{\reviewed{\ensuremath{4.9}}}
\expandafter\def\csname GW230609_064958_MBTAHANFORDSNR\endcsname{\reviewed{\ensuremath{5.7}}}
\expandafter\def\csname GW230610_061439_MBTAHANFORDSNR\endcsname{\reviewed{\text{--}}}
\expandafter\def\csname GW230615_160825_MBTAHANFORDSNR\endcsname{\reviewed{\text{--}}}
\expandafter\def\csname GW230618_102550_MBTAHANFORDSNR\endcsname{\reviewed{\text{--}}}
\expandafter\def\csname GW230624_113103_MBTAHANFORDSNR\endcsname{\reviewed{\ensuremath{8.1}}}
\expandafter\def\csname GW230624_214944_MBTAHANFORDSNR\endcsname{\reviewed{\text{--}}}
\expandafter\def\csname GW230625_211655_MBTAHANFORDSNR\endcsname{\reviewed{\ensuremath{5.9}}}
\expandafter\def\csname GW230627_015337_MBTAHANFORDSNR\endcsname{\reviewed{\ensuremath{21.7}}}
\expandafter\def\csname GW230628_231200_MBTAHANFORDSNR\endcsname{\reviewed{\ensuremath{12.5}}}
\expandafter\def\csname GW230630_070659_MBTAHANFORDSNR\endcsname{\reviewed{\text{--}}}
\expandafter\def\csname GW230630_125806_MBTAHANFORDSNR\endcsname{\reviewed{\ensuremath{5.0}}}
\expandafter\def\csname GW230630_234532_MBTAHANFORDSNR\endcsname{\reviewed{\ensuremath{7.4}}}
\expandafter\def\csname GW230702_162025_MBTAHANFORDSNR\endcsname{\reviewed{\ensuremath{5.2}}}
\expandafter\def\csname GW230702_185453_MBTAHANFORDSNR\endcsname{\reviewed{\ensuremath{5.9}}}
\expandafter\def\csname GW230704_021211_MBTAHANFORDSNR\endcsname{\reviewed{\ensuremath{5.0}}}
\expandafter\def\csname GW230704_212616_MBTAHANFORDSNR\endcsname{\reviewed{\ensuremath{4.6}}}
\expandafter\def\csname GW230706_104333_MBTAHANFORDSNR\endcsname{\reviewed{\text{--}}}
\expandafter\def\csname GW230707_124047_MBTAHANFORDSNR\endcsname{\reviewed{\ensuremath{5.7}}}
\expandafter\def\csname GW230708_053705_MBTAHANFORDSNR\endcsname{\reviewed{\ensuremath{7.1}}}
\expandafter\def\csname GW230708_071859_MBTAHANFORDSNR\endcsname{\reviewed{\ensuremath{5.7}}}
\expandafter\def\csname GW230708_230935_MBTAHANFORDSNR\endcsname{\reviewed{\ensuremath{7.6}}}
\expandafter\def\csname GW230709_063445_MBTAHANFORDSNR\endcsname{\reviewed{\ensuremath{4.6}}}
\expandafter\def\csname GW230709_122727_MBTAHANFORDSNR\endcsname{\reviewed{\ensuremath{7.3}}}
\expandafter\def\csname GW230712_090405_MBTAHANFORDSNR\endcsname{\reviewed{\text{--}}}
\expandafter\def\csname GW230717_102139_MBTAHANFORDSNR\endcsname{\reviewed{\ensuremath{4.9}}}
\expandafter\def\csname GW230721_222634_MBTAHANFORDSNR\endcsname{\reviewed{\ensuremath{4.9}}}
\expandafter\def\csname GW230723_084820_MBTAHANFORDSNR\endcsname{\reviewed{\text{--}}}
\expandafter\def\csname GW230723_101834_MBTAHANFORDSNR\endcsname{\reviewed{\ensuremath{7.4}}}
\expandafter\def\csname GW230726_002940_MBTAHANFORDSNR\endcsname{\reviewed{\text{--}}}
\expandafter\def\csname GW230728_083628_MBTAHANFORDSNR\endcsname{\reviewed{\text{--}}}
\expandafter\def\csname GW230729_082317_MBTAHANFORDSNR\endcsname{\reviewed{\text{--}}}
\expandafter\def\csname GW230731_215307_MBTAHANFORDSNR\endcsname{\reviewed{\ensuremath{8.0}}}
\expandafter\def\csname GW230803_033412_MBTAHANFORDSNR\endcsname{\reviewed{\ensuremath{6.6}}}
\expandafter\def\csname GW230805_034249_MBTAHANFORDSNR\endcsname{\reviewed{\ensuremath{6.3}}}
\expandafter\def\csname GW230806_204041_MBTAHANFORDSNR\endcsname{\reviewed{\ensuremath{7.2}}}
\expandafter\def\csname GW230807_205045_MBTAHANFORDSNR\endcsname{\reviewed{\text{--}}}
\expandafter\def\csname GW230811_032116_MBTAHANFORDSNR\endcsname{\reviewed{\ensuremath{6.8}}}
\expandafter\def\csname GW230814_061920_MBTAHANFORDSNR\endcsname{\reviewed{\ensuremath{7.9}}}
\expandafter\def\csname GW230814_230901_MBTAHANFORDSNR\endcsname{\reviewed{\text{--}}}
\expandafter\def\csname GW230817_212349_MBTAHANFORDSNR\endcsname{\reviewed{\ensuremath{5.6}}}
\expandafter\def\csname GW230819_171910_MBTAHANFORDSNR\endcsname{\reviewed{\text{--}}}
\expandafter\def\csname GW230820_212515_MBTAHANFORDSNR\endcsname{\reviewed{\ensuremath{7.6}}}
\expandafter\def\csname GW230822_230337_MBTAHANFORDSNR\endcsname{\reviewed{\ensuremath{4.5}}}
\expandafter\def\csname GW230823_142524_MBTAHANFORDSNR\endcsname{\reviewed{\ensuremath{7.6}}}
\expandafter\def\csname GW230824_033047_MBTAHANFORDSNR\endcsname{\reviewed{\ensuremath{6.9}}}
\expandafter\def\csname GW230824_135331_MBTAHANFORDSNR\endcsname{\reviewed{\text{--}}}
\expandafter\def\csname GW230825_041334_MBTAHANFORDSNR\endcsname{\reviewed{\ensuremath{6.8}}}
\expandafter\def\csname GW230830_064744_MBTAHANFORDSNR\endcsname{\reviewed{\text{--}}}
\expandafter\def\csname GW230831_015414_MBTAHANFORDSNR\endcsname{\reviewed{\ensuremath{6.7}}}
\expandafter\def\csname GW230831_134621_MBTAHANFORDSNR\endcsname{\reviewed{\ensuremath{5.7}}}
\expandafter\def\csname GW230902_122814_MBTAHANFORDSNR\endcsname{\reviewed{\ensuremath{4.8}}}
\expandafter\def\csname GW230902_150325_MBTAHANFORDSNR\endcsname{\reviewed{\text{--}}}
\expandafter\def\csname GW230902_172430_MBTAHANFORDSNR\endcsname{\reviewed{\ensuremath{5.9}}}
\expandafter\def\csname GW230902_224555_MBTAHANFORDSNR\endcsname{\reviewed{\text{--}}}
\expandafter\def\csname GW230904_051013_MBTAHANFORDSNR\endcsname{\reviewed{\ensuremath{6.1}}}
\expandafter\def\csname GW230904_152545_MBTAHANFORDSNR\endcsname{\reviewed{\ensuremath{5.8}}}
\expandafter\def\csname GW230911_195324_MBTAHANFORDSNR\endcsname{\reviewed{\text{--}}}
\expandafter\def\csname GW230914_111401_MBTAHANFORDSNR\endcsname{\reviewed{\ensuremath{10.5}}}
\expandafter\def\csname GW230919_215712_MBTAHANFORDSNR\endcsname{\reviewed{\ensuremath{11.4}}}
\expandafter\def\csname GW230920_064709_MBTAHANFORDSNR\endcsname{\reviewed{\ensuremath{7.5}}}
\expandafter\def\csname GW230920_071124_MBTAHANFORDSNR\endcsname{\reviewed{\ensuremath{7.2}}}
\expandafter\def\csname GW230922_020344_MBTAHANFORDSNR\endcsname{\reviewed{\ensuremath{6.6}}}
\expandafter\def\csname GW230922_040658_MBTAHANFORDSNR\endcsname{\reviewed{\ensuremath{7.6}}}
\expandafter\def\csname GW230924_124453_MBTAHANFORDSNR\endcsname{\reviewed{\ensuremath{9.7}}}
\expandafter\def\csname GW230925_143957_MBTAHANFORDSNR\endcsname{\reviewed{\ensuremath{5.0}}}
\expandafter\def\csname GW230927_043729_MBTAHANFORDSNR\endcsname{\reviewed{\ensuremath{8.8}}}
\expandafter\def\csname GW230927_153832_MBTAHANFORDSNR\endcsname{\reviewed{\ensuremath{12.1}}}
\expandafter\def\csname GW230928_215827_MBTAHANFORDSNR\endcsname{\reviewed{\ensuremath{6.9}}}
\expandafter\def\csname GW230930_110730_MBTAHANFORDSNR\endcsname{\reviewed{\ensuremath{6.0}}}
\expandafter\def\csname GW231001_140220_MBTAHANFORDSNR\endcsname{\reviewed{\ensuremath{7.6}}}
\expandafter\def\csname GW231002_143916_MBTAHANFORDSNR\endcsname{\reviewed{\ensuremath{4.8}}}
\expandafter\def\csname GW231004_232346_MBTAHANFORDSNR\endcsname{\reviewed{\text{--}}}
\expandafter\def\csname GW231005_021030_MBTAHANFORDSNR\endcsname{\reviewed{\ensuremath{6.6}}}
\expandafter\def\csname GW231005_091549_MBTAHANFORDSNR\endcsname{\reviewed{\ensuremath{6.1}}}
\expandafter\def\csname GW231005_144455_MBTAHANFORDSNR\endcsname{\reviewed{\text{--}}}
\expandafter\def\csname GW231007_134720_MBTAHANFORDSNR\endcsname{\reviewed{\text{--}}}
\expandafter\def\csname GW231008_142521_MBTAHANFORDSNR\endcsname{\reviewed{\ensuremath{6.2}}}
\expandafter\def\csname GW231013_135504_MBTAHANFORDSNR\endcsname{\reviewed{\text{--}}}
\expandafter\def\csname GW231014_040532_MBTAHANFORDSNR\endcsname{\reviewed{\ensuremath{6.1}}}
\expandafter\def\csname GW231018_233037_MBTAHANFORDSNR\endcsname{\reviewed{\ensuremath{5.3}}}
\expandafter\def\csname GW231020_142947_MBTAHANFORDSNR\endcsname{\reviewed{\ensuremath{10.2}}}
\expandafter\def\csname GW231024_023603_MBTAHANFORDSNR\endcsname{\reviewed{\text{--}}}
\expandafter\def\csname GW231025_142306_MBTAHANFORDSNR\endcsname{\reviewed{\text{--}}}
\expandafter\def\csname GW231026_130704_MBTAHANFORDSNR\endcsname{\reviewed{\ensuremath{6.0}}}
\expandafter\def\csname GW231028_153006_MBTAHANFORDSNR\endcsname{\reviewed{\ensuremath{12.5}}}
\expandafter\def\csname GW231029_111508_MBTAHANFORDSNR\endcsname{\reviewed{\text{--}}}
\expandafter\def\csname GW231102_052214_MBTAHANFORDSNR\endcsname{\reviewed{\ensuremath{5.9}}}
\expandafter\def\csname GW231102_071736_MBTAHANFORDSNR\endcsname{\reviewed{\ensuremath{10.3}}}
\expandafter\def\csname GW231102_232433_MBTAHANFORDSNR\endcsname{\reviewed{\ensuremath{5.2}}}
\expandafter\def\csname GW231104_133418_MBTAHANFORDSNR\endcsname{\reviewed{\ensuremath{7.8}}}
\expandafter\def\csname GW231108_125142_MBTAHANFORDSNR\endcsname{\reviewed{\ensuremath{8.4}}}
\expandafter\def\csname GW231110_040320_MBTAHANFORDSNR\endcsname{\reviewed{\ensuremath{6.8}}}
\expandafter\def\csname GW231113_062050_MBTAHANFORDSNR\endcsname{\reviewed{\ensuremath{5.8}}}
\expandafter\def\csname GW231113_112825_MBTAHANFORDSNR\endcsname{\reviewed{\text{--}}}
\expandafter\def\csname GW231113_122623_MBTAHANFORDSNR\endcsname{\reviewed{\ensuremath{5.4}}}
\expandafter\def\csname GW231113_150041_MBTAHANFORDSNR\endcsname{\reviewed{\ensuremath{6.4}}}
\expandafter\def\csname GW231113_200417_MBTAHANFORDSNR\endcsname{\reviewed{\ensuremath{8.0}}}
\expandafter\def\csname GW231114_043211_MBTAHANFORDSNR\endcsname{\reviewed{\ensuremath{7.4}}}
\expandafter\def\csname GW231118_005626_MBTAHANFORDSNR\endcsname{\reviewed{\ensuremath{7.7}}}
\expandafter\def\csname GW231118_071402_MBTAHANFORDSNR\endcsname{\reviewed{\ensuremath{6.8}}}
\expandafter\def\csname GW231118_090602_MBTAHANFORDSNR\endcsname{\reviewed{\ensuremath{7.8}}}
\expandafter\def\csname GW231119_075248_MBTAHANFORDSNR\endcsname{\reviewed{\ensuremath{5.3}}}
\expandafter\def\csname GW231120_022103_MBTAHANFORDSNR\endcsname{\reviewed{\ensuremath{6.2}}}
\expandafter\def\csname GW231123_135430_MBTAHANFORDSNR\endcsname{\reviewed{\ensuremath{10.9}}}
\expandafter\def\csname GW231126_010928_MBTAHANFORDSNR\endcsname{\reviewed{\ensuremath{6.5}}}
\expandafter\def\csname GW231127_061546_MBTAHANFORDSNR\endcsname{\reviewed{\ensuremath{6.2}}}
\expandafter\def\csname GW231127_165300_MBTAHANFORDSNR\endcsname{\reviewed{\ensuremath{7.9}}}
\expandafter\def\csname GW231129_081745_MBTAHANFORDSNR\endcsname{\reviewed{\ensuremath{6.6}}}
\expandafter\def\csname GW231204_090648_MBTAHANFORDSNR\endcsname{\reviewed{\text{--}}}
\expandafter\def\csname GW231206_010629_MBTAHANFORDSNR\endcsname{\reviewed{\ensuremath{6.3}}}
\expandafter\def\csname GW231206_233134_MBTAHANFORDSNR\endcsname{\reviewed{\ensuremath{6.6}}}
\expandafter\def\csname GW231206_233901_MBTAHANFORDSNR\endcsname{\reviewed{\ensuremath{11.8}}}
\expandafter\def\csname GW231213_111417_MBTAHANFORDSNR\endcsname{\reviewed{\ensuremath{6.5}}}
\expandafter\def\csname GW231220_173406_MBTAHANFORDSNR\endcsname{\reviewed{\text{--}}}
\expandafter\def\csname GW231221_135041_MBTAHANFORDSNR\endcsname{\reviewed{\ensuremath{6.4}}}
\expandafter\def\csname GW231223_032836_MBTAHANFORDSNR\endcsname{\reviewed{\ensuremath{6.5}}}
\expandafter\def\csname GW231223_075055_MBTAHANFORDSNR\endcsname{\reviewed{\ensuremath{7.0}}}
\expandafter\def\csname GW231223_202619_MBTAHANFORDSNR\endcsname{\reviewed{\text{--}}}
\expandafter\def\csname GW231224_024321_MBTAHANFORDSNR\endcsname{\reviewed{\ensuremath{8.6}}}
\expandafter\def\csname GW231226_101520_MBTAHANFORDSNR\endcsname{\reviewed{\ensuremath{26.4}}}
\expandafter\def\csname GW231230_170116_MBTAHANFORDSNR\endcsname{\reviewed{\text{--}}}
\expandafter\def\csname GW231231_120147_MBTAHANFORDSNR\endcsname{\reviewed{\ensuremath{6.7}}}
\expandafter\def\csname GW231231_154016_MBTAHANFORDSNR\endcsname{\reviewed{\text{--}}}
\expandafter\def\csname GW240104_164932_MBTAHANFORDSNR\endcsname{\reviewed{\text{--}}}
\expandafter\def\csname GW240105_151143_MBTAHANFORDSNR\endcsname{\reviewed{\text{--}}}
\expandafter\def\csname GW240107_013215_MBTAHANFORDSNR\endcsname{\reviewed{\ensuremath{8.0}}}
\expandafter\def\csname GW240109_050431_MBTAHANFORDSNR\endcsname{\reviewed{\text{--}}}

\expandafter\def\csname GW230517_044807_MBTAVIRGOSNR\endcsname{\reviewed{\text{--}}}
\expandafter\def\csname GW230518_125908_MBTAVIRGOSNR\endcsname{\reviewed{\text{--}}}
\expandafter\def\csname GW230528_145129_MBTAVIRGOSNR\endcsname{\reviewed{\text{--}}}
\expandafter\def\csname GW230529_181500_MBTAVIRGOSNR\endcsname{\reviewed{\text{--}}}
\expandafter\def\csname GW230531_141100_MBTAVIRGOSNR\endcsname{\reviewed{\text{--}}}
\expandafter\def\csname GW230601_224134_MBTAVIRGOSNR\endcsname{\reviewed{\text{--}}}
\expandafter\def\csname GW230603_174756_MBTAVIRGOSNR\endcsname{\reviewed{\text{--}}}
\expandafter\def\csname GW230605_065343_MBTAVIRGOSNR\endcsname{\reviewed{\text{--}}}
\expandafter\def\csname GW230606_004305_MBTAVIRGOSNR\endcsname{\reviewed{\text{--}}}
\expandafter\def\csname GW230606_024545_MBTAVIRGOSNR\endcsname{\reviewed{\text{--}}}
\expandafter\def\csname GW230606_065320_MBTAVIRGOSNR\endcsname{\reviewed{\text{--}}}
\expandafter\def\csname GW230608_205047_MBTAVIRGOSNR\endcsname{\reviewed{\text{--}}}
\expandafter\def\csname GW230609_010824_MBTAVIRGOSNR\endcsname{\reviewed{\text{--}}}
\expandafter\def\csname GW230609_064958_MBTAVIRGOSNR\endcsname{\reviewed{\text{--}}}
\expandafter\def\csname GW230610_061439_MBTAVIRGOSNR\endcsname{\reviewed{\text{--}}}
\expandafter\def\csname GW230615_160825_MBTAVIRGOSNR\endcsname{\reviewed{\text{--}}}
\expandafter\def\csname GW230618_102550_MBTAVIRGOSNR\endcsname{\reviewed{\text{--}}}
\expandafter\def\csname GW230624_113103_MBTAVIRGOSNR\endcsname{\reviewed{\text{--}}}
\expandafter\def\csname GW230624_214944_MBTAVIRGOSNR\endcsname{\reviewed{\text{--}}}
\expandafter\def\csname GW230625_211655_MBTAVIRGOSNR\endcsname{\reviewed{\text{--}}}
\expandafter\def\csname GW230627_015337_MBTAVIRGOSNR\endcsname{\reviewed{\text{--}}}
\expandafter\def\csname GW230628_231200_MBTAVIRGOSNR\endcsname{\reviewed{\text{--}}}
\expandafter\def\csname GW230630_070659_MBTAVIRGOSNR\endcsname{\reviewed{\text{--}}}
\expandafter\def\csname GW230630_125806_MBTAVIRGOSNR\endcsname{\reviewed{\text{--}}}
\expandafter\def\csname GW230630_234532_MBTAVIRGOSNR\endcsname{\reviewed{\text{--}}}
\expandafter\def\csname GW230702_162025_MBTAVIRGOSNR\endcsname{\reviewed{\text{--}}}
\expandafter\def\csname GW230702_185453_MBTAVIRGOSNR\endcsname{\reviewed{\text{--}}}
\expandafter\def\csname GW230704_021211_MBTAVIRGOSNR\endcsname{\reviewed{\text{--}}}
\expandafter\def\csname GW230704_212616_MBTAVIRGOSNR\endcsname{\reviewed{\text{--}}}
\expandafter\def\csname GW230706_104333_MBTAVIRGOSNR\endcsname{\reviewed{\text{--}}}
\expandafter\def\csname GW230707_124047_MBTAVIRGOSNR\endcsname{\reviewed{\text{--}}}
\expandafter\def\csname GW230708_053705_MBTAVIRGOSNR\endcsname{\reviewed{\text{--}}}
\expandafter\def\csname GW230708_071859_MBTAVIRGOSNR\endcsname{\reviewed{\text{--}}}
\expandafter\def\csname GW230708_230935_MBTAVIRGOSNR\endcsname{\reviewed{\text{--}}}
\expandafter\def\csname GW230709_063445_MBTAVIRGOSNR\endcsname{\reviewed{\text{--}}}
\expandafter\def\csname GW230709_122727_MBTAVIRGOSNR\endcsname{\reviewed{\text{--}}}
\expandafter\def\csname GW230712_090405_MBTAVIRGOSNR\endcsname{\reviewed{\text{--}}}
\expandafter\def\csname GW230717_102139_MBTAVIRGOSNR\endcsname{\reviewed{\text{--}}}
\expandafter\def\csname GW230721_222634_MBTAVIRGOSNR\endcsname{\reviewed{\text{--}}}
\expandafter\def\csname GW230723_084820_MBTAVIRGOSNR\endcsname{\reviewed{\text{--}}}
\expandafter\def\csname GW230723_101834_MBTAVIRGOSNR\endcsname{\reviewed{\text{--}}}
\expandafter\def\csname GW230726_002940_MBTAVIRGOSNR\endcsname{\reviewed{\text{--}}}
\expandafter\def\csname GW230728_083628_MBTAVIRGOSNR\endcsname{\reviewed{\text{--}}}
\expandafter\def\csname GW230729_082317_MBTAVIRGOSNR\endcsname{\reviewed{\text{--}}}
\expandafter\def\csname GW230731_215307_MBTAVIRGOSNR\endcsname{\reviewed{\text{--}}}
\expandafter\def\csname GW230803_033412_MBTAVIRGOSNR\endcsname{\reviewed{\text{--}}}
\expandafter\def\csname GW230805_034249_MBTAVIRGOSNR\endcsname{\reviewed{\text{--}}}
\expandafter\def\csname GW230806_204041_MBTAVIRGOSNR\endcsname{\reviewed{\text{--}}}
\expandafter\def\csname GW230807_205045_MBTAVIRGOSNR\endcsname{\reviewed{\text{--}}}
\expandafter\def\csname GW230811_032116_MBTAVIRGOSNR\endcsname{\reviewed{\text{--}}}
\expandafter\def\csname GW230814_061920_MBTAVIRGOSNR\endcsname{\reviewed{\text{--}}}
\expandafter\def\csname GW230814_230901_MBTAVIRGOSNR\endcsname{\reviewed{\text{--}}}
\expandafter\def\csname GW230817_212349_MBTAVIRGOSNR\endcsname{\reviewed{\text{--}}}
\expandafter\def\csname GW230819_171910_MBTAVIRGOSNR\endcsname{\reviewed{\text{--}}}
\expandafter\def\csname GW230820_212515_MBTAVIRGOSNR\endcsname{\reviewed{\text{--}}}
\expandafter\def\csname GW230822_230337_MBTAVIRGOSNR\endcsname{\reviewed{\text{--}}}
\expandafter\def\csname GW230823_142524_MBTAVIRGOSNR\endcsname{\reviewed{\text{--}}}
\expandafter\def\csname GW230824_033047_MBTAVIRGOSNR\endcsname{\reviewed{\text{--}}}
\expandafter\def\csname GW230824_135331_MBTAVIRGOSNR\endcsname{\reviewed{\text{--}}}
\expandafter\def\csname GW230825_041334_MBTAVIRGOSNR\endcsname{\reviewed{\text{--}}}
\expandafter\def\csname GW230830_064744_MBTAVIRGOSNR\endcsname{\reviewed{\text{--}}}
\expandafter\def\csname GW230831_015414_MBTAVIRGOSNR\endcsname{\reviewed{\text{--}}}
\expandafter\def\csname GW230831_134621_MBTAVIRGOSNR\endcsname{\reviewed{\text{--}}}
\expandafter\def\csname GW230902_122814_MBTAVIRGOSNR\endcsname{\reviewed{\text{--}}}
\expandafter\def\csname GW230902_150325_MBTAVIRGOSNR\endcsname{\reviewed{\text{--}}}
\expandafter\def\csname GW230902_172430_MBTAVIRGOSNR\endcsname{\reviewed{\text{--}}}
\expandafter\def\csname GW230902_224555_MBTAVIRGOSNR\endcsname{\reviewed{\text{--}}}
\expandafter\def\csname GW230904_051013_MBTAVIRGOSNR\endcsname{\reviewed{\text{--}}}
\expandafter\def\csname GW230904_152545_MBTAVIRGOSNR\endcsname{\reviewed{\text{--}}}
\expandafter\def\csname GW230911_195324_MBTAVIRGOSNR\endcsname{\reviewed{\text{--}}}
\expandafter\def\csname GW230914_111401_MBTAVIRGOSNR\endcsname{\reviewed{\text{--}}}
\expandafter\def\csname GW230919_215712_MBTAVIRGOSNR\endcsname{\reviewed{\text{--}}}
\expandafter\def\csname GW230920_064709_MBTAVIRGOSNR\endcsname{\reviewed{\text{--}}}
\expandafter\def\csname GW230920_071124_MBTAVIRGOSNR\endcsname{\reviewed{\text{--}}}
\expandafter\def\csname GW230922_020344_MBTAVIRGOSNR\endcsname{\reviewed{\text{--}}}
\expandafter\def\csname GW230922_040658_MBTAVIRGOSNR\endcsname{\reviewed{\text{--}}}
\expandafter\def\csname GW230924_124453_MBTAVIRGOSNR\endcsname{\reviewed{\text{--}}}
\expandafter\def\csname GW230925_143957_MBTAVIRGOSNR\endcsname{\reviewed{\text{--}}}
\expandafter\def\csname GW230927_043729_MBTAVIRGOSNR\endcsname{\reviewed{\text{--}}}
\expandafter\def\csname GW230927_153832_MBTAVIRGOSNR\endcsname{\reviewed{\text{--}}}
\expandafter\def\csname GW230928_215827_MBTAVIRGOSNR\endcsname{\reviewed{\text{--}}}
\expandafter\def\csname GW230930_110730_MBTAVIRGOSNR\endcsname{\reviewed{\text{--}}}
\expandafter\def\csname GW231001_140220_MBTAVIRGOSNR\endcsname{\reviewed{\text{--}}}
\expandafter\def\csname GW231002_143916_MBTAVIRGOSNR\endcsname{\reviewed{\text{--}}}
\expandafter\def\csname GW231004_232346_MBTAVIRGOSNR\endcsname{\reviewed{\text{--}}}
\expandafter\def\csname GW231005_021030_MBTAVIRGOSNR\endcsname{\reviewed{\text{--}}}
\expandafter\def\csname GW231005_091549_MBTAVIRGOSNR\endcsname{\reviewed{\text{--}}}
\expandafter\def\csname GW231005_144455_MBTAVIRGOSNR\endcsname{\reviewed{\text{--}}}
\expandafter\def\csname GW231007_134720_MBTAVIRGOSNR\endcsname{\reviewed{\text{--}}}
\expandafter\def\csname GW231008_142521_MBTAVIRGOSNR\endcsname{\reviewed{\text{--}}}
\expandafter\def\csname GW231013_135504_MBTAVIRGOSNR\endcsname{\reviewed{\text{--}}}
\expandafter\def\csname GW231014_040532_MBTAVIRGOSNR\endcsname{\reviewed{\text{--}}}
\expandafter\def\csname GW231018_233037_MBTAVIRGOSNR\endcsname{\reviewed{\text{--}}}
\expandafter\def\csname GW231020_142947_MBTAVIRGOSNR\endcsname{\reviewed{\text{--}}}
\expandafter\def\csname GW231024_023603_MBTAVIRGOSNR\endcsname{\reviewed{\text{--}}}
\expandafter\def\csname GW231025_142306_MBTAVIRGOSNR\endcsname{\reviewed{\text{--}}}
\expandafter\def\csname GW231026_130704_MBTAVIRGOSNR\endcsname{\reviewed{\text{--}}}
\expandafter\def\csname GW231028_153006_MBTAVIRGOSNR\endcsname{\reviewed{\text{--}}}
\expandafter\def\csname GW231029_111508_MBTAVIRGOSNR\endcsname{\reviewed{\text{--}}}
\expandafter\def\csname GW231102_052214_MBTAVIRGOSNR\endcsname{\reviewed{\text{--}}}
\expandafter\def\csname GW231102_071736_MBTAVIRGOSNR\endcsname{\reviewed{\text{--}}}
\expandafter\def\csname GW231102_232433_MBTAVIRGOSNR\endcsname{\reviewed{\text{--}}}
\expandafter\def\csname GW231104_133418_MBTAVIRGOSNR\endcsname{\reviewed{\text{--}}}
\expandafter\def\csname GW231108_125142_MBTAVIRGOSNR\endcsname{\reviewed{\text{--}}}
\expandafter\def\csname GW231110_040320_MBTAVIRGOSNR\endcsname{\reviewed{\text{--}}}
\expandafter\def\csname GW231113_062050_MBTAVIRGOSNR\endcsname{\reviewed{\text{--}}}
\expandafter\def\csname GW231113_112825_MBTAVIRGOSNR\endcsname{\reviewed{\text{--}}}
\expandafter\def\csname GW231113_122623_MBTAVIRGOSNR\endcsname{\reviewed{\text{--}}}
\expandafter\def\csname GW231113_150041_MBTAVIRGOSNR\endcsname{\reviewed{\text{--}}}
\expandafter\def\csname GW231113_200417_MBTAVIRGOSNR\endcsname{\reviewed{\text{--}}}
\expandafter\def\csname GW231114_043211_MBTAVIRGOSNR\endcsname{\reviewed{\text{--}}}
\expandafter\def\csname GW231118_005626_MBTAVIRGOSNR\endcsname{\reviewed{\text{--}}}
\expandafter\def\csname GW231118_071402_MBTAVIRGOSNR\endcsname{\reviewed{\text{--}}}
\expandafter\def\csname GW231118_090602_MBTAVIRGOSNR\endcsname{\reviewed{\text{--}}}
\expandafter\def\csname GW231119_075248_MBTAVIRGOSNR\endcsname{\reviewed{\text{--}}}
\expandafter\def\csname GW231120_022103_MBTAVIRGOSNR\endcsname{\reviewed{\text{--}}}
\expandafter\def\csname GW231123_135430_MBTAVIRGOSNR\endcsname{\reviewed{\text{--}}}
\expandafter\def\csname GW231126_010928_MBTAVIRGOSNR\endcsname{\reviewed{\text{--}}}
\expandafter\def\csname GW231127_061546_MBTAVIRGOSNR\endcsname{\reviewed{\text{--}}}
\expandafter\def\csname GW231127_165300_MBTAVIRGOSNR\endcsname{\reviewed{\text{--}}}
\expandafter\def\csname GW231129_081745_MBTAVIRGOSNR\endcsname{\reviewed{\text{--}}}
\expandafter\def\csname GW231204_090648_MBTAVIRGOSNR\endcsname{\reviewed{\text{--}}}
\expandafter\def\csname GW231206_010629_MBTAVIRGOSNR\endcsname{\reviewed{\text{--}}}
\expandafter\def\csname GW231206_233134_MBTAVIRGOSNR\endcsname{\reviewed{\text{--}}}
\expandafter\def\csname GW231206_233901_MBTAVIRGOSNR\endcsname{\reviewed{\text{--}}}
\expandafter\def\csname GW231213_111417_MBTAVIRGOSNR\endcsname{\reviewed{\text{--}}}
\expandafter\def\csname GW231220_173406_MBTAVIRGOSNR\endcsname{\reviewed{\text{--}}}
\expandafter\def\csname GW231221_135041_MBTAVIRGOSNR\endcsname{\reviewed{\text{--}}}
\expandafter\def\csname GW231223_032836_MBTAVIRGOSNR\endcsname{\reviewed{\text{--}}}
\expandafter\def\csname GW231223_075055_MBTAVIRGOSNR\endcsname{\reviewed{\text{--}}}
\expandafter\def\csname GW231223_202619_MBTAVIRGOSNR\endcsname{\reviewed{\text{--}}}
\expandafter\def\csname GW231224_024321_MBTAVIRGOSNR\endcsname{\reviewed{\text{--}}}
\expandafter\def\csname GW231226_101520_MBTAVIRGOSNR\endcsname{\reviewed{\text{--}}}
\expandafter\def\csname GW231230_170116_MBTAVIRGOSNR\endcsname{\reviewed{\text{--}}}
\expandafter\def\csname GW231231_120147_MBTAVIRGOSNR\endcsname{\reviewed{\text{--}}}
\expandafter\def\csname GW231231_154016_MBTAVIRGOSNR\endcsname{\reviewed{\text{--}}}
\expandafter\def\csname GW240104_164932_MBTAVIRGOSNR\endcsname{\reviewed{\text{--}}}
\expandafter\def\csname GW240105_151143_MBTAVIRGOSNR\endcsname{\reviewed{\text{--}}}
\expandafter\def\csname GW240107_013215_MBTAVIRGOSNR\endcsname{\reviewed{\text{--}}}
\expandafter\def\csname GW240109_050431_MBTAVIRGOSNR\endcsname{\reviewed{\text{--}}}

\expandafter\def\csname GW230517_044807_MBTAMEETSFARTHRESH\endcsname{\reviewed{}}
\expandafter\def\csname GW230518_125908_MBTAMEETSFARTHRESH\endcsname{\reviewed{}}
\expandafter\def\csname GW230528_145129_MBTAMEETSFARTHRESH\endcsname{\reviewed{}}
\expandafter\def\csname GW230529_181500_MBTAMEETSFARTHRESH\endcsname{\reviewed{}}
\expandafter\def\csname GW230531_141100_MBTAMEETSFARTHRESH\endcsname{\reviewed{}}
\expandafter\def\csname GW230601_224134_MBTAMEETSFARTHRESH\endcsname{\reviewed{}}
\expandafter\def\csname GW230603_174756_MBTAMEETSFARTHRESH\endcsname{\reviewed{\it }}
\expandafter\def\csname GW230605_065343_MBTAMEETSFARTHRESH\endcsname{\reviewed{}}
\expandafter\def\csname GW230606_004305_MBTAMEETSFARTHRESH\endcsname{\reviewed{\it }}
\expandafter\def\csname GW230606_024545_MBTAMEETSFARTHRESH\endcsname{\reviewed{}}
\expandafter\def\csname GW230606_065320_MBTAMEETSFARTHRESH\endcsname{\reviewed{}}
\expandafter\def\csname GW230608_205047_MBTAMEETSFARTHRESH\endcsname{\reviewed{}}
\expandafter\def\csname GW230609_010824_MBTAMEETSFARTHRESH\endcsname{\reviewed{\it }}
\expandafter\def\csname GW230609_064958_MBTAMEETSFARTHRESH\endcsname{\reviewed{\it }}
\expandafter\def\csname GW230610_061439_MBTAMEETSFARTHRESH\endcsname{\reviewed{}}
\expandafter\def\csname GW230615_160825_MBTAMEETSFARTHRESH\endcsname{\reviewed{}}
\expandafter\def\csname GW230618_102550_MBTAMEETSFARTHRESH\endcsname{\reviewed{}}
\expandafter\def\csname GW230624_113103_MBTAMEETSFARTHRESH\endcsname{\reviewed{}}
\expandafter\def\csname GW230624_214944_MBTAMEETSFARTHRESH\endcsname{\reviewed{}}
\expandafter\def\csname GW230625_211655_MBTAMEETSFARTHRESH\endcsname{\reviewed{\it }}
\expandafter\def\csname GW230627_015337_MBTAMEETSFARTHRESH\endcsname{\reviewed{}}
\expandafter\def\csname GW230628_231200_MBTAMEETSFARTHRESH\endcsname{\reviewed{}}
\expandafter\def\csname GW230630_070659_MBTAMEETSFARTHRESH\endcsname{\reviewed{}}
\expandafter\def\csname GW230630_125806_MBTAMEETSFARTHRESH\endcsname{\reviewed{\it }}
\expandafter\def\csname GW230630_234532_MBTAMEETSFARTHRESH\endcsname{\reviewed{}}
\expandafter\def\csname GW230702_162025_MBTAMEETSFARTHRESH\endcsname{\reviewed{\it }}
\expandafter\def\csname GW230702_185453_MBTAMEETSFARTHRESH\endcsname{\reviewed{}}
\expandafter\def\csname GW230704_021211_MBTAMEETSFARTHRESH\endcsname{\reviewed{\it }}
\expandafter\def\csname GW230704_212616_MBTAMEETSFARTHRESH\endcsname{\reviewed{}}
\expandafter\def\csname GW230706_104333_MBTAMEETSFARTHRESH\endcsname{\reviewed{}}
\expandafter\def\csname GW230707_124047_MBTAMEETSFARTHRESH\endcsname{\reviewed{}}
\expandafter\def\csname GW230708_053705_MBTAMEETSFARTHRESH\endcsname{\reviewed{\it }}
\expandafter\def\csname GW230708_071859_MBTAMEETSFARTHRESH\endcsname{\reviewed{\it }}
\expandafter\def\csname GW230708_230935_MBTAMEETSFARTHRESH\endcsname{\reviewed{}}
\expandafter\def\csname GW230709_063445_MBTAMEETSFARTHRESH\endcsname{\reviewed{\it }}
\expandafter\def\csname GW230709_122727_MBTAMEETSFARTHRESH\endcsname{\reviewed{\it }}
\expandafter\def\csname GW230712_090405_MBTAMEETSFARTHRESH\endcsname{\reviewed{}}
\expandafter\def\csname GW230717_102139_MBTAMEETSFARTHRESH\endcsname{\reviewed{\it }}
\expandafter\def\csname GW230721_222634_MBTAMEETSFARTHRESH\endcsname{\reviewed{\it }}
\expandafter\def\csname GW230723_084820_MBTAMEETSFARTHRESH\endcsname{\reviewed{}}
\expandafter\def\csname GW230723_101834_MBTAMEETSFARTHRESH\endcsname{\reviewed{}}
\expandafter\def\csname GW230726_002940_MBTAMEETSFARTHRESH\endcsname{\reviewed{}}
\expandafter\def\csname GW230728_083628_MBTAMEETSFARTHRESH\endcsname{\reviewed{}}
\expandafter\def\csname GW230729_082317_MBTAMEETSFARTHRESH\endcsname{\reviewed{}}
\expandafter\def\csname GW230731_215307_MBTAMEETSFARTHRESH\endcsname{\reviewed{}}
\expandafter\def\csname GW230803_033412_MBTAMEETSFARTHRESH\endcsname{\reviewed{\it }}
\expandafter\def\csname GW230805_034249_MBTAMEETSFARTHRESH\endcsname{\reviewed{\it }}
\expandafter\def\csname GW230806_204041_MBTAMEETSFARTHRESH\endcsname{\reviewed{}}
\expandafter\def\csname GW230807_205045_MBTAMEETSFARTHRESH\endcsname{\reviewed{}}
\expandafter\def\csname GW230811_032116_MBTAMEETSFARTHRESH\endcsname{\reviewed{}}
\expandafter\def\csname GW230814_061920_MBTAMEETSFARTHRESH\endcsname{\reviewed{}}
\expandafter\def\csname GW230814_230901_MBTAMEETSFARTHRESH\endcsname{\reviewed{}}
\expandafter\def\csname GW230817_212349_MBTAMEETSFARTHRESH\endcsname{\reviewed{\it }}
\expandafter\def\csname GW230819_171910_MBTAMEETSFARTHRESH\endcsname{\reviewed{}}
\expandafter\def\csname GW230820_212515_MBTAMEETSFARTHRESH\endcsname{\reviewed{}}
\expandafter\def\csname GW230822_230337_MBTAMEETSFARTHRESH\endcsname{\reviewed{\it }}
\expandafter\def\csname GW230823_142524_MBTAMEETSFARTHRESH\endcsname{\reviewed{\it }}
\expandafter\def\csname GW230824_033047_MBTAMEETSFARTHRESH\endcsname{\reviewed{}}
\expandafter\def\csname GW230824_135331_MBTAMEETSFARTHRESH\endcsname{\reviewed{}}
\expandafter\def\csname GW230825_041334_MBTAMEETSFARTHRESH\endcsname{\reviewed{\it }}
\expandafter\def\csname GW230830_064744_MBTAMEETSFARTHRESH\endcsname{\reviewed{}}
\expandafter\def\csname GW230831_015414_MBTAMEETSFARTHRESH\endcsname{\reviewed{\it }}
\expandafter\def\csname GW230831_134621_MBTAMEETSFARTHRESH\endcsname{\reviewed{\it }}
\expandafter\def\csname GW230902_122814_MBTAMEETSFARTHRESH\endcsname{\reviewed{\it }}
\expandafter\def\csname GW230902_150325_MBTAMEETSFARTHRESH\endcsname{\reviewed{}}
\expandafter\def\csname GW230902_172430_MBTAMEETSFARTHRESH\endcsname{\reviewed{\it }}
\expandafter\def\csname GW230902_224555_MBTAMEETSFARTHRESH\endcsname{\reviewed{}}
\expandafter\def\csname GW230904_051013_MBTAMEETSFARTHRESH\endcsname{\reviewed{}}
\expandafter\def\csname GW230904_152545_MBTAMEETSFARTHRESH\endcsname{\reviewed{\it }}
\expandafter\def\csname GW230911_195324_MBTAMEETSFARTHRESH\endcsname{\reviewed{}}
\expandafter\def\csname GW230914_111401_MBTAMEETSFARTHRESH\endcsname{\reviewed{}}
\expandafter\def\csname GW230919_215712_MBTAMEETSFARTHRESH\endcsname{\reviewed{}}
\expandafter\def\csname GW230920_064709_MBTAMEETSFARTHRESH\endcsname{\reviewed{\it }}
\expandafter\def\csname GW230920_071124_MBTAMEETSFARTHRESH\endcsname{\reviewed{}}
\expandafter\def\csname GW230922_020344_MBTAMEETSFARTHRESH\endcsname{\reviewed{}}
\expandafter\def\csname GW230922_040658_MBTAMEETSFARTHRESH\endcsname{\reviewed{}}
\expandafter\def\csname GW230924_124453_MBTAMEETSFARTHRESH\endcsname{\reviewed{}}
\expandafter\def\csname GW230925_143957_MBTAMEETSFARTHRESH\endcsname{\reviewed{\it }}
\expandafter\def\csname GW230927_043729_MBTAMEETSFARTHRESH\endcsname{\reviewed{}}
\expandafter\def\csname GW230927_153832_MBTAMEETSFARTHRESH\endcsname{\reviewed{}}
\expandafter\def\csname GW230928_215827_MBTAMEETSFARTHRESH\endcsname{\reviewed{\it }}
\expandafter\def\csname GW230930_110730_MBTAMEETSFARTHRESH\endcsname{\reviewed{\it }}
\expandafter\def\csname GW231001_140220_MBTAMEETSFARTHRESH\endcsname{\reviewed{}}
\expandafter\def\csname GW231002_143916_MBTAMEETSFARTHRESH\endcsname{\reviewed{\it }}
\expandafter\def\csname GW231004_232346_MBTAMEETSFARTHRESH\endcsname{\reviewed{}}
\expandafter\def\csname GW231005_021030_MBTAMEETSFARTHRESH\endcsname{\reviewed{}}
\expandafter\def\csname GW231005_091549_MBTAMEETSFARTHRESH\endcsname{\reviewed{\it }}
\expandafter\def\csname GW231005_144455_MBTAMEETSFARTHRESH\endcsname{\reviewed{}}
\expandafter\def\csname GW231007_134720_MBTAMEETSFARTHRESH\endcsname{\reviewed{}}
\expandafter\def\csname GW231008_142521_MBTAMEETSFARTHRESH\endcsname{\reviewed{\it }}
\expandafter\def\csname GW231013_135504_MBTAMEETSFARTHRESH\endcsname{\reviewed{}}
\expandafter\def\csname GW231014_040532_MBTAMEETSFARTHRESH\endcsname{\reviewed{\it }}
\expandafter\def\csname GW231018_233037_MBTAMEETSFARTHRESH\endcsname{\reviewed{}}
\expandafter\def\csname GW231020_142947_MBTAMEETSFARTHRESH\endcsname{\reviewed{}}
\expandafter\def\csname GW231024_023603_MBTAMEETSFARTHRESH\endcsname{\reviewed{}}
\expandafter\def\csname GW231025_142306_MBTAMEETSFARTHRESH\endcsname{\reviewed{}}
\expandafter\def\csname GW231026_130704_MBTAMEETSFARTHRESH\endcsname{\reviewed{\it }}
\expandafter\def\csname GW231028_153006_MBTAMEETSFARTHRESH\endcsname{\reviewed{}}
\expandafter\def\csname GW231029_111508_MBTAMEETSFARTHRESH\endcsname{\reviewed{}}
\expandafter\def\csname GW231102_052214_MBTAMEETSFARTHRESH\endcsname{\reviewed{\it }}
\expandafter\def\csname GW231102_071736_MBTAMEETSFARTHRESH\endcsname{\reviewed{}}
\expandafter\def\csname GW231102_232433_MBTAMEETSFARTHRESH\endcsname{\reviewed{\it }}
\expandafter\def\csname GW231104_133418_MBTAMEETSFARTHRESH\endcsname{\reviewed{}}
\expandafter\def\csname GW231108_125142_MBTAMEETSFARTHRESH\endcsname{\reviewed{}}
\expandafter\def\csname GW231110_040320_MBTAMEETSFARTHRESH\endcsname{\reviewed{}}
\expandafter\def\csname GW231113_062050_MBTAMEETSFARTHRESH\endcsname{\reviewed{\it }}
\expandafter\def\csname GW231113_112825_MBTAMEETSFARTHRESH\endcsname{\reviewed{}}
\expandafter\def\csname GW231113_122623_MBTAMEETSFARTHRESH\endcsname{\reviewed{\it }}
\expandafter\def\csname GW231113_150041_MBTAMEETSFARTHRESH\endcsname{\reviewed{\it }}
\expandafter\def\csname GW231113_200417_MBTAMEETSFARTHRESH\endcsname{\reviewed{}}
\expandafter\def\csname GW231114_043211_MBTAMEETSFARTHRESH\endcsname{\reviewed{}}
\expandafter\def\csname GW231118_005626_MBTAMEETSFARTHRESH\endcsname{\reviewed{}}
\expandafter\def\csname GW231118_071402_MBTAMEETSFARTHRESH\endcsname{\reviewed{}}
\expandafter\def\csname GW231118_090602_MBTAMEETSFARTHRESH\endcsname{\reviewed{}}
\expandafter\def\csname GW231119_075248_MBTAMEETSFARTHRESH\endcsname{\reviewed{\it }}
\expandafter\def\csname GW231120_022103_MBTAMEETSFARTHRESH\endcsname{\reviewed{\it }}
\expandafter\def\csname GW231123_135430_MBTAMEETSFARTHRESH\endcsname{\reviewed{}}
\expandafter\def\csname GW231126_010928_MBTAMEETSFARTHRESH\endcsname{\reviewed{\it }}
\expandafter\def\csname GW231127_061546_MBTAMEETSFARTHRESH\endcsname{\reviewed{\it }}
\expandafter\def\csname GW231127_165300_MBTAMEETSFARTHRESH\endcsname{\reviewed{}}
\expandafter\def\csname GW231129_081745_MBTAMEETSFARTHRESH\endcsname{\reviewed{\it }}
\expandafter\def\csname GW231204_090648_MBTAMEETSFARTHRESH\endcsname{\reviewed{}}
\expandafter\def\csname GW231206_010629_MBTAMEETSFARTHRESH\endcsname{\reviewed{\it }}
\expandafter\def\csname GW231206_233134_MBTAMEETSFARTHRESH\endcsname{\reviewed{}}
\expandafter\def\csname GW231206_233901_MBTAMEETSFARTHRESH\endcsname{\reviewed{}}
\expandafter\def\csname GW231213_111417_MBTAMEETSFARTHRESH\endcsname{\reviewed{}}
\expandafter\def\csname GW231220_173406_MBTAMEETSFARTHRESH\endcsname{\reviewed{}}
\expandafter\def\csname GW231221_135041_MBTAMEETSFARTHRESH\endcsname{\reviewed{\it }}
\expandafter\def\csname GW231223_032836_MBTAMEETSFARTHRESH\endcsname{\reviewed{\it }}
\expandafter\def\csname GW231223_075055_MBTAMEETSFARTHRESH\endcsname{\reviewed{\it }}
\expandafter\def\csname GW231223_202619_MBTAMEETSFARTHRESH\endcsname{\reviewed{}}
\expandafter\def\csname GW231224_024321_MBTAMEETSFARTHRESH\endcsname{\reviewed{}}
\expandafter\def\csname GW231226_101520_MBTAMEETSFARTHRESH\endcsname{\reviewed{}}
\expandafter\def\csname GW231230_170116_MBTAMEETSFARTHRESH\endcsname{\reviewed{}}
\expandafter\def\csname GW231231_120147_MBTAMEETSFARTHRESH\endcsname{\reviewed{\it }}
\expandafter\def\csname GW231231_154016_MBTAMEETSFARTHRESH\endcsname{\reviewed{}}
\expandafter\def\csname GW240104_164932_MBTAMEETSFARTHRESH\endcsname{\reviewed{}}
\expandafter\def\csname GW240105_151143_MBTAMEETSFARTHRESH\endcsname{\reviewed{}}
\expandafter\def\csname GW240107_013215_MBTAMEETSFARTHRESH\endcsname{\reviewed{}}
\expandafter\def\csname GW240109_050431_MBTAMEETSFARTHRESH\endcsname{\reviewed{}}

\expandafter\def\csname GW230517_044807_PYCBCFAR\endcsname{\reviewed{\text{--}}}
\expandafter\def\csname GW230518_125908_PYCBCFAR\endcsname{\reviewed{\ensuremath{7.1 \times 10^{-4}}}}
\expandafter\def\csname GW230528_145129_PYCBCFAR\endcsname{\reviewed{\text{--}}}
\expandafter\def\csname GW230529_181500_PYCBCFAR\endcsname{\reviewed{\ensuremath{1.0 \times 10^{-3}}}}
\expandafter\def\csname GW230531_141100_PYCBCFAR\endcsname{\reviewed{\ensuremath{3.5}}}
\expandafter\def\csname GW230601_224134_PYCBCFAR\endcsname{\reviewed{\ensuremath{2.8 \times 10^{-4}}}}
\expandafter\def\csname GW230603_174756_PYCBCFAR\endcsname{\reviewed{\ensuremath{4.0}}}
\expandafter\def\csname GW230605_065343_PYCBCFAR\endcsname{\reviewed{\ensuremath{1.3 \times 10^{-5}}}}
\expandafter\def\csname GW230606_004305_PYCBCFAR\endcsname{\reviewed{\ensuremath{4.1 \times 10^{-4}}}}
\expandafter\def\csname GW230606_024545_PYCBCFAR\endcsname{\reviewed{\ensuremath{1.5}}}
\expandafter\def\csname GW230606_065320_PYCBCFAR\endcsname{\reviewed{\text{--}}}
\expandafter\def\csname GW230608_205047_PYCBCFAR\endcsname{\reviewed{\text{--}}}
\expandafter\def\csname GW230609_010824_PYCBCFAR\endcsname{\reviewed{\ensuremath{2.7}}}
\expandafter\def\csname GW230609_064958_PYCBCFAR\endcsname{\reviewed{\ensuremath{1.0 \times 10^{-4}}}}
\expandafter\def\csname GW230610_061439_PYCBCFAR\endcsname{\reviewed{\text{--}}}
\expandafter\def\csname GW230615_160825_PYCBCFAR\endcsname{\reviewed{\text{--}}}
\expandafter\def\csname GW230618_102550_PYCBCFAR\endcsname{\reviewed{\ensuremath{11}}}
\expandafter\def\csname GW230624_113103_PYCBCFAR\endcsname{\reviewed{\ensuremath{0.0011}}}
\expandafter\def\csname GW230624_214944_PYCBCFAR\endcsname{\reviewed{\ensuremath{2.2}}}
\expandafter\def\csname GW230625_211655_PYCBCFAR\endcsname{\reviewed{\ensuremath{9.8}}}
\expandafter\def\csname GW230627_015337_PYCBCFAR\endcsname{\reviewed{\ensuremath{< \ensuremath{1.0 \times 10^{-5}}}}}
\expandafter\def\csname GW230628_231200_PYCBCFAR\endcsname{\reviewed{\ensuremath{< \ensuremath{1.0 \times 10^{-5}}}}}
\expandafter\def\csname GW230630_070659_PYCBCFAR\endcsname{\reviewed{\text{--}}}
\expandafter\def\csname GW230630_125806_PYCBCFAR\endcsname{\reviewed{\ensuremath{0.048}}}
\expandafter\def\csname GW230630_234532_PYCBCFAR\endcsname{\reviewed{\ensuremath{0.023}}}
\expandafter\def\csname GW230702_162025_PYCBCFAR\endcsname{\reviewed{\text{--}}}
\expandafter\def\csname GW230702_185453_PYCBCFAR\endcsname{\reviewed{\ensuremath{0.0020}}}
\expandafter\def\csname GW230704_021211_PYCBCFAR\endcsname{\reviewed{\ensuremath{0.037}}}
\expandafter\def\csname GW230704_212616_PYCBCFAR\endcsname{\reviewed{\text{--}}}
\expandafter\def\csname GW230706_104333_PYCBCFAR\endcsname{\reviewed{\ensuremath{0.25}}}
\expandafter\def\csname GW230707_124047_PYCBCFAR\endcsname{\reviewed{\ensuremath{4.2 \times 10^{-4}}}}
\expandafter\def\csname GW230708_053705_PYCBCFAR\endcsname{\reviewed{\ensuremath{0.028}}}
\expandafter\def\csname GW230708_071859_PYCBCFAR\endcsname{\reviewed{\ensuremath{130}}}
\expandafter\def\csname GW230708_230935_PYCBCFAR\endcsname{\reviewed{\ensuremath{0.0010}}}
\expandafter\def\csname GW230709_063445_PYCBCFAR\endcsname{\reviewed{\ensuremath{3.3}}}
\expandafter\def\csname GW230709_122727_PYCBCFAR\endcsname{\reviewed{\ensuremath{9.7 \times 10^{-4}}}}
\expandafter\def\csname GW230712_090405_PYCBCFAR\endcsname{\reviewed{\ensuremath{67}}}
\expandafter\def\csname GW230717_102139_PYCBCFAR\endcsname{\reviewed{\ensuremath{6.8}}}
\expandafter\def\csname GW230721_222634_PYCBCFAR\endcsname{\reviewed{\text{--}}}
\expandafter\def\csname GW230723_084820_PYCBCFAR\endcsname{\reviewed{\text{--}}}
\expandafter\def\csname GW230723_101834_PYCBCFAR\endcsname{\reviewed{\ensuremath{2.2 \times 10^{-4}}}}
\expandafter\def\csname GW230726_002940_PYCBCFAR\endcsname{\reviewed{\ensuremath{4.5}}}
\expandafter\def\csname GW230728_083628_PYCBCFAR\endcsname{\reviewed{\text{--}}}
\expandafter\def\csname GW230729_082317_PYCBCFAR\endcsname{\reviewed{\ensuremath{4.7}}}
\expandafter\def\csname GW230731_215307_PYCBCFAR\endcsname{\reviewed{\ensuremath{< \ensuremath{1.0 \times 10^{-5}}}}}
\expandafter\def\csname GW230803_033412_PYCBCFAR\endcsname{\reviewed{\ensuremath{0.044}}}
\expandafter\def\csname GW230805_034249_PYCBCFAR\endcsname{\reviewed{\ensuremath{2.9 \times 10^{-4}}}}
\expandafter\def\csname GW230806_204041_PYCBCFAR\endcsname{\reviewed{\ensuremath{0.0035}}}
\expandafter\def\csname GW230807_205045_PYCBCFAR\endcsname{\reviewed{\text{--}}}
\expandafter\def\csname GW230811_032116_PYCBCFAR\endcsname{\reviewed{\ensuremath{< \ensuremath{1.0 \times 10^{-5}}}}}
\expandafter\def\csname GW230814_061920_PYCBCFAR\endcsname{\reviewed{\ensuremath{7.0 \times 10^{-4}}}}
\expandafter\def\csname GW230814_230901_PYCBCFAR\endcsname{\reviewed{\ensuremath{1.0 \times 10^{-3}}}}
\expandafter\def\csname GW230817_212349_PYCBCFAR\endcsname{\reviewed{\ensuremath{2.0}}}
\expandafter\def\csname GW230819_171910_PYCBCFAR\endcsname{\reviewed{\ensuremath{3.5}}}
\expandafter\def\csname GW230820_212515_PYCBCFAR\endcsname{\reviewed{\ensuremath{0.28}}}
\expandafter\def\csname GW230822_230337_PYCBCFAR\endcsname{\reviewed{\ensuremath{2.0}}}
\expandafter\def\csname GW230823_142524_PYCBCFAR\endcsname{\reviewed{\ensuremath{130}}}
\expandafter\def\csname GW230824_033047_PYCBCFAR\endcsname{\reviewed{\ensuremath{< \ensuremath{1.0 \times 10^{-5}}}}}
\expandafter\def\csname GW230824_135331_PYCBCFAR\endcsname{\reviewed{\text{--}}}
\expandafter\def\csname GW230825_041334_PYCBCFAR\endcsname{\reviewed{\ensuremath{0.24}}}
\expandafter\def\csname GW230830_064744_PYCBCFAR\endcsname{\reviewed{\text{--}}}
\expandafter\def\csname GW230831_015414_PYCBCFAR\endcsname{\reviewed{\ensuremath{0.036}}}
\expandafter\def\csname GW230831_134621_PYCBCFAR\endcsname{\reviewed{\ensuremath{2.8}}}
\expandafter\def\csname GW230902_122814_PYCBCFAR\endcsname{\reviewed{\text{--}}}
\expandafter\def\csname GW230902_150325_PYCBCFAR\endcsname{\reviewed{\text{--}}}
\expandafter\def\csname GW230902_172430_PYCBCFAR\endcsname{\reviewed{\ensuremath{10}}}
\expandafter\def\csname GW230902_224555_PYCBCFAR\endcsname{\reviewed{\ensuremath{14}}}
\expandafter\def\csname GW230904_051013_PYCBCFAR\endcsname{\reviewed{\ensuremath{2.9 \times 10^{-4}}}}
\expandafter\def\csname GW230904_152545_PYCBCFAR\endcsname{\reviewed{\ensuremath{4.4}}}
\expandafter\def\csname GW230911_195324_PYCBCFAR\endcsname{\reviewed{\ensuremath{1.0 \times 10^{-3}}}}
\expandafter\def\csname GW230914_111401_PYCBCFAR\endcsname{\reviewed{\ensuremath{< \ensuremath{1.0 \times 10^{-5}}}}}
\expandafter\def\csname GW230919_215712_PYCBCFAR\endcsname{\reviewed{\ensuremath{< \ensuremath{1.0 \times 10^{-5}}}}}
\expandafter\def\csname GW230920_064709_PYCBCFAR\endcsname{\reviewed{\ensuremath{3.2}}}
\expandafter\def\csname GW230920_071124_PYCBCFAR\endcsname{\reviewed{\ensuremath{3.3 \times 10^{-4}}}}
\expandafter\def\csname GW230922_020344_PYCBCFAR\endcsname{\reviewed{\ensuremath{3.4 \times 10^{-4}}}}
\expandafter\def\csname GW230922_040658_PYCBCFAR\endcsname{\reviewed{\ensuremath{5.3 \times 10^{-4}}}}
\expandafter\def\csname GW230924_124453_PYCBCFAR\endcsname{\reviewed{\ensuremath{< \ensuremath{1.0 \times 10^{-5}}}}}
\expandafter\def\csname GW230925_143957_PYCBCFAR\endcsname{\reviewed{\text{--}}}
\expandafter\def\csname GW230927_043729_PYCBCFAR\endcsname{\reviewed{\ensuremath{< \ensuremath{1.0 \times 10^{-5}}}}}
\expandafter\def\csname GW230927_153832_PYCBCFAR\endcsname{\reviewed{\ensuremath{< \ensuremath{1.0 \times 10^{-5}}}}}
\expandafter\def\csname GW230928_215827_PYCBCFAR\endcsname{\reviewed{\ensuremath{6.0 \times 10^{-4}}}}
\expandafter\def\csname GW230930_110730_PYCBCFAR\endcsname{\reviewed{\ensuremath{0.095}}}
\expandafter\def\csname GW231001_140220_PYCBCFAR\endcsname{\reviewed{\ensuremath{2.1 \times 10^{-4}}}}
\expandafter\def\csname GW231002_143916_PYCBCFAR\endcsname{\reviewed{\ensuremath{430}}}
\expandafter\def\csname GW231004_232346_PYCBCFAR\endcsname{\reviewed{\text{--}}}
\expandafter\def\csname GW231005_021030_PYCBCFAR\endcsname{\reviewed{\ensuremath{0.023}}}
\expandafter\def\csname GW231005_091549_PYCBCFAR\endcsname{\reviewed{\ensuremath{0.59}}}
\expandafter\def\csname GW231005_144455_PYCBCFAR\endcsname{\reviewed{\ensuremath{14}}}
\expandafter\def\csname GW231007_134720_PYCBCFAR\endcsname{\reviewed{\text{--}}}
\expandafter\def\csname GW231008_142521_PYCBCFAR\endcsname{\reviewed{\ensuremath{0.017}}}
\expandafter\def\csname GW231013_135504_PYCBCFAR\endcsname{\reviewed{\ensuremath{15}}}
\expandafter\def\csname GW231014_040532_PYCBCFAR\endcsname{\reviewed{\ensuremath{0.55}}}
\expandafter\def\csname GW231018_233037_PYCBCFAR\endcsname{\reviewed{\ensuremath{42}}}
\expandafter\def\csname GW231020_142947_PYCBCFAR\endcsname{\reviewed{\ensuremath{< \ensuremath{1.0 \times 10^{-5}}}}}
\expandafter\def\csname GW231024_023603_PYCBCFAR\endcsname{\reviewed{\text{--}}}
\expandafter\def\csname GW231025_142306_PYCBCFAR\endcsname{\reviewed{\text{--}}}
\expandafter\def\csname GW231026_130704_PYCBCFAR\endcsname{\reviewed{\ensuremath{0.76}}}
\expandafter\def\csname GW231028_153006_PYCBCFAR\endcsname{\reviewed{\ensuremath{< \ensuremath{1.0 \times 10^{-5}}}}}
\expandafter\def\csname GW231029_111508_PYCBCFAR\endcsname{\reviewed{\text{--}}}
\expandafter\def\csname GW231102_052214_PYCBCFAR\endcsname{\reviewed{\text{--}}}
\expandafter\def\csname GW231102_071736_PYCBCFAR\endcsname{\reviewed{\ensuremath{< \ensuremath{1.0 \times 10^{-5}}}}}
\expandafter\def\csname GW231102_232433_PYCBCFAR\endcsname{\reviewed{\text{--}}}
\expandafter\def\csname GW231104_133418_PYCBCFAR\endcsname{\reviewed{\ensuremath{< \ensuremath{1.0 \times 10^{-5}}}}}
\expandafter\def\csname GW231108_125142_PYCBCFAR\endcsname{\reviewed{\ensuremath{< \ensuremath{1.0 \times 10^{-5}}}}}
\expandafter\def\csname GW231110_040320_PYCBCFAR\endcsname{\reviewed{\ensuremath{< \ensuremath{1.0 \times 10^{-5}}}}}
\expandafter\def\csname GW231113_062050_PYCBCFAR\endcsname{\reviewed{\ensuremath{170}}}
\expandafter\def\csname GW231113_112825_PYCBCFAR\endcsname{\reviewed{\text{--}}}
\expandafter\def\csname GW231113_122623_PYCBCFAR\endcsname{\reviewed{\ensuremath{0.063}}}
\expandafter\def\csname GW231113_150041_PYCBCFAR\endcsname{\reviewed{\ensuremath{0.50}}}
\expandafter\def\csname GW231113_200417_PYCBCFAR\endcsname{\reviewed{\ensuremath{2.7 \times 10^{-5}}}}
\expandafter\def\csname GW231114_043211_PYCBCFAR\endcsname{\reviewed{\ensuremath{6.2 \times 10^{-4}}}}
\expandafter\def\csname GW231118_005626_PYCBCFAR\endcsname{\reviewed{\ensuremath{1.1 \times 10^{-5}}}}
\expandafter\def\csname GW231118_071402_PYCBCFAR\endcsname{\reviewed{\ensuremath{2.2 \times 10^{-4}}}}
\expandafter\def\csname GW231118_090602_PYCBCFAR\endcsname{\reviewed{\ensuremath{1.0 \times 10^{-5}}}}
\expandafter\def\csname GW231119_075248_PYCBCFAR\endcsname{\reviewed{\ensuremath{0.0029}}}
\expandafter\def\csname GW231120_022103_PYCBCFAR\endcsname{\reviewed{\ensuremath{1.6}}}
\expandafter\def\csname GW231123_135430_PYCBCFAR\endcsname{\reviewed{\ensuremath{0.0020}}}
\expandafter\def\csname GW231126_010928_PYCBCFAR\endcsname{\reviewed{\ensuremath{2.1}}}
\expandafter\def\csname GW231127_061546_PYCBCFAR\endcsname{\reviewed{\ensuremath{140}}}
\expandafter\def\csname GW231127_165300_PYCBCFAR\endcsname{\reviewed{\ensuremath{0.23}}}
\expandafter\def\csname GW231129_081745_PYCBCFAR\endcsname{\reviewed{\ensuremath{0.35}}}
\expandafter\def\csname GW231204_090648_PYCBCFAR\endcsname{\reviewed{\text{--}}}
\expandafter\def\csname GW231206_010629_PYCBCFAR\endcsname{\reviewed{\ensuremath{31}}}
\expandafter\def\csname GW231206_233134_PYCBCFAR\endcsname{\reviewed{\ensuremath{1.6 \times 10^{-5}}}}
\expandafter\def\csname GW231206_233901_PYCBCFAR\endcsname{\reviewed{\ensuremath{1.6 \times 10^{-5}}}}
\expandafter\def\csname GW231213_111417_PYCBCFAR\endcsname{\reviewed{\ensuremath{4.9 \times 10^{-5}}}}
\expandafter\def\csname GW231220_173406_PYCBCFAR\endcsname{\reviewed{\ensuremath{3.0}}}
\expandafter\def\csname GW231221_135041_PYCBCFAR\endcsname{\reviewed{\ensuremath{110}}}
\expandafter\def\csname GW231223_032836_PYCBCFAR\endcsname{\reviewed{\ensuremath{4.4 \times 10^{-4}}}}
\expandafter\def\csname GW231223_075055_PYCBCFAR\endcsname{\reviewed{\ensuremath{0.23}}}
\expandafter\def\csname GW231223_202619_PYCBCFAR\endcsname{\reviewed{\ensuremath{0.0020}}}
\expandafter\def\csname GW231224_024321_PYCBCFAR\endcsname{\reviewed{\ensuremath{< \ensuremath{1.0 \times 10^{-5}}}}}
\expandafter\def\csname GW231226_101520_PYCBCFAR\endcsname{\reviewed{\ensuremath{< \ensuremath{1.0 \times 10^{-5}}}}}
\expandafter\def\csname GW231230_170116_PYCBCFAR\endcsname{\reviewed{\text{--}}}
\expandafter\def\csname GW231231_120147_PYCBCFAR\endcsname{\reviewed{\ensuremath{2.0}}}
\expandafter\def\csname GW231231_154016_PYCBCFAR\endcsname{\reviewed{\ensuremath{1.0 \times 10^{-3}}}}
\expandafter\def\csname GW240104_164932_PYCBCFAR\endcsname{\reviewed{\ensuremath{0.042}}}
\expandafter\def\csname GW240105_151143_PYCBCFAR\endcsname{\reviewed{\ensuremath{3.3}}}
\expandafter\def\csname GW240107_013215_PYCBCFAR\endcsname{\reviewed{\ensuremath{0.0094}}}
\expandafter\def\csname GW240109_050431_PYCBCFAR\endcsname{\reviewed{\ensuremath{1.0 \times 10^{-3}}}}

\expandafter\def\csname GW230517_044807_PYCBCIFAR\endcsname{\reviewed{\text{--}}}
\expandafter\def\csname GW230518_125908_PYCBCIFAR\endcsname{\reviewed{\ensuremath{1.4 \times 10^{3}}}}
\expandafter\def\csname GW230528_145129_PYCBCIFAR\endcsname{\reviewed{\text{--}}}
\expandafter\def\csname GW230529_181500_PYCBCIFAR\endcsname{\reviewed{\ensuremath{1.0 \times 10^{3}}}}
\expandafter\def\csname GW230531_141100_PYCBCIFAR\endcsname{\reviewed{\ensuremath{0.29}}}
\expandafter\def\csname GW230601_224134_PYCBCIFAR\endcsname{\reviewed{\ensuremath{3.5 \times 10^{3}}}}
\expandafter\def\csname GW230603_174756_PYCBCIFAR\endcsname{\reviewed{\ensuremath{0.25}}}
\expandafter\def\csname GW230605_065343_PYCBCIFAR\endcsname{\reviewed{\ensuremath{7.6 \times 10^{4}}}}
\expandafter\def\csname GW230606_004305_PYCBCIFAR\endcsname{\reviewed{\ensuremath{2.4 \times 10^{3}}}}
\expandafter\def\csname GW230606_024545_PYCBCIFAR\endcsname{\reviewed{\ensuremath{0.67}}}
\expandafter\def\csname GW230606_065320_PYCBCIFAR\endcsname{\reviewed{\text{--}}}
\expandafter\def\csname GW230608_205047_PYCBCIFAR\endcsname{\reviewed{\text{--}}}
\expandafter\def\csname GW230609_010824_PYCBCIFAR\endcsname{\reviewed{\ensuremath{0.37}}}
\expandafter\def\csname GW230609_064958_PYCBCIFAR\endcsname{\reviewed{\ensuremath{9.8 \times 10^{3}}}}
\expandafter\def\csname GW230610_061439_PYCBCIFAR\endcsname{\reviewed{\text{--}}}
\expandafter\def\csname GW230615_160825_PYCBCIFAR\endcsname{\reviewed{\text{--}}}
\expandafter\def\csname GW230618_102550_PYCBCIFAR\endcsname{\reviewed{\ensuremath{0.089}}}
\expandafter\def\csname GW230624_113103_PYCBCIFAR\endcsname{\reviewed{\ensuremath{900}}}
\expandafter\def\csname GW230624_214944_PYCBCIFAR\endcsname{\reviewed{\ensuremath{0.45}}}
\expandafter\def\csname GW230625_211655_PYCBCIFAR\endcsname{\reviewed{\ensuremath{0.10}}}
\expandafter\def\csname GW230627_015337_PYCBCIFAR\endcsname{\reviewed{\ensuremath{1.0 \times 10^{5}}}}
\expandafter\def\csname GW230628_231200_PYCBCIFAR\endcsname{\reviewed{\ensuremath{1.0 \times 10^{5}}}}
\expandafter\def\csname GW230630_070659_PYCBCIFAR\endcsname{\reviewed{\text{--}}}
\expandafter\def\csname GW230630_125806_PYCBCIFAR\endcsname{\reviewed{\ensuremath{21}}}
\expandafter\def\csname GW230630_234532_PYCBCIFAR\endcsname{\reviewed{\ensuremath{44}}}
\expandafter\def\csname GW230702_162025_PYCBCIFAR\endcsname{\reviewed{\text{--}}}
\expandafter\def\csname GW230702_185453_PYCBCIFAR\endcsname{\reviewed{\ensuremath{500}}}
\expandafter\def\csname GW230704_021211_PYCBCIFAR\endcsname{\reviewed{\ensuremath{27}}}
\expandafter\def\csname GW230704_212616_PYCBCIFAR\endcsname{\reviewed{\text{--}}}
\expandafter\def\csname GW230706_104333_PYCBCIFAR\endcsname{\reviewed{\ensuremath{4.0}}}
\expandafter\def\csname GW230707_124047_PYCBCIFAR\endcsname{\reviewed{\ensuremath{2.4 \times 10^{3}}}}
\expandafter\def\csname GW230708_053705_PYCBCIFAR\endcsname{\reviewed{\ensuremath{36}}}
\expandafter\def\csname GW230708_071859_PYCBCIFAR\endcsname{\reviewed{\ensuremath{0.0080}}}
\expandafter\def\csname GW230708_230935_PYCBCIFAR\endcsname{\reviewed{\ensuremath{980}}}
\expandafter\def\csname GW230709_063445_PYCBCIFAR\endcsname{\reviewed{\ensuremath{0.31}}}
\expandafter\def\csname GW230709_122727_PYCBCIFAR\endcsname{\reviewed{\ensuremath{1.0 \times 10^{3}}}}
\expandafter\def\csname GW230712_090405_PYCBCIFAR\endcsname{\reviewed{\ensuremath{0.015}}}
\expandafter\def\csname GW230717_102139_PYCBCIFAR\endcsname{\reviewed{\ensuremath{0.15}}}
\expandafter\def\csname GW230721_222634_PYCBCIFAR\endcsname{\reviewed{\text{--}}}
\expandafter\def\csname GW230723_084820_PYCBCIFAR\endcsname{\reviewed{\text{--}}}
\expandafter\def\csname GW230723_101834_PYCBCIFAR\endcsname{\reviewed{\ensuremath{4.6 \times 10^{3}}}}
\expandafter\def\csname GW230726_002940_PYCBCIFAR\endcsname{\reviewed{\ensuremath{0.22}}}
\expandafter\def\csname GW230728_083628_PYCBCIFAR\endcsname{\reviewed{\text{--}}}
\expandafter\def\csname GW230729_082317_PYCBCIFAR\endcsname{\reviewed{\ensuremath{0.21}}}
\expandafter\def\csname GW230731_215307_PYCBCIFAR\endcsname{\reviewed{\ensuremath{1.0 \times 10^{5}}}}
\expandafter\def\csname GW230803_033412_PYCBCIFAR\endcsname{\reviewed{\ensuremath{23}}}
\expandafter\def\csname GW230805_034249_PYCBCIFAR\endcsname{\reviewed{\ensuremath{3.5 \times 10^{3}}}}
\expandafter\def\csname GW230806_204041_PYCBCIFAR\endcsname{\reviewed{\ensuremath{290}}}
\expandafter\def\csname GW230807_205045_PYCBCIFAR\endcsname{\reviewed{\text{--}}}
\expandafter\def\csname GW230811_032116_PYCBCIFAR\endcsname{\reviewed{\ensuremath{1.0 \times 10^{5}}}}
\expandafter\def\csname GW230814_061920_PYCBCIFAR\endcsname{\reviewed{\ensuremath{1.4 \times 10^{3}}}}
\expandafter\def\csname GW230814_230901_PYCBCIFAR\endcsname{\reviewed{\ensuremath{1.0 \times 10^{3}}}}
\expandafter\def\csname GW230817_212349_PYCBCIFAR\endcsname{\reviewed{\ensuremath{0.50}}}
\expandafter\def\csname GW230819_171910_PYCBCIFAR\endcsname{\reviewed{\ensuremath{0.29}}}
\expandafter\def\csname GW230820_212515_PYCBCIFAR\endcsname{\reviewed{\ensuremath{3.5}}}
\expandafter\def\csname GW230822_230337_PYCBCIFAR\endcsname{\reviewed{\ensuremath{0.51}}}
\expandafter\def\csname GW230823_142524_PYCBCIFAR\endcsname{\reviewed{\ensuremath{0.0075}}}
\expandafter\def\csname GW230824_033047_PYCBCIFAR\endcsname{\reviewed{\ensuremath{1.0 \times 10^{5}}}}
\expandafter\def\csname GW230824_135331_PYCBCIFAR\endcsname{\reviewed{\text{--}}}
\expandafter\def\csname GW230825_041334_PYCBCIFAR\endcsname{\reviewed{\ensuremath{4.1}}}
\expandafter\def\csname GW230830_064744_PYCBCIFAR\endcsname{\reviewed{\text{--}}}
\expandafter\def\csname GW230831_015414_PYCBCIFAR\endcsname{\reviewed{\ensuremath{28}}}
\expandafter\def\csname GW230831_134621_PYCBCIFAR\endcsname{\reviewed{\ensuremath{0.35}}}
\expandafter\def\csname GW230902_122814_PYCBCIFAR\endcsname{\reviewed{\text{--}}}
\expandafter\def\csname GW230902_150325_PYCBCIFAR\endcsname{\reviewed{\text{--}}}
\expandafter\def\csname GW230902_172430_PYCBCIFAR\endcsname{\reviewed{\ensuremath{0.099}}}
\expandafter\def\csname GW230902_224555_PYCBCIFAR\endcsname{\reviewed{\ensuremath{0.073}}}
\expandafter\def\csname GW230904_051013_PYCBCIFAR\endcsname{\reviewed{\ensuremath{3.5 \times 10^{3}}}}
\expandafter\def\csname GW230904_152545_PYCBCIFAR\endcsname{\reviewed{\ensuremath{0.23}}}
\expandafter\def\csname GW230911_195324_PYCBCIFAR\endcsname{\reviewed{\ensuremath{1.0 \times 10^{3}}}}
\expandafter\def\csname GW230914_111401_PYCBCIFAR\endcsname{\reviewed{\ensuremath{1.0 \times 10^{5}}}}
\expandafter\def\csname GW230919_215712_PYCBCIFAR\endcsname{\reviewed{\ensuremath{1.0 \times 10^{5}}}}
\expandafter\def\csname GW230920_064709_PYCBCIFAR\endcsname{\reviewed{\ensuremath{0.32}}}
\expandafter\def\csname GW230920_071124_PYCBCIFAR\endcsname{\reviewed{\ensuremath{3.0 \times 10^{3}}}}
\expandafter\def\csname GW230922_020344_PYCBCIFAR\endcsname{\reviewed{\ensuremath{2.9 \times 10^{3}}}}
\expandafter\def\csname GW230922_040658_PYCBCIFAR\endcsname{\reviewed{\ensuremath{1.9 \times 10^{3}}}}
\expandafter\def\csname GW230924_124453_PYCBCIFAR\endcsname{\reviewed{\ensuremath{1.0 \times 10^{5}}}}
\expandafter\def\csname GW230925_143957_PYCBCIFAR\endcsname{\reviewed{\text{--}}}
\expandafter\def\csname GW230927_043729_PYCBCIFAR\endcsname{\reviewed{\ensuremath{1.0 \times 10^{5}}}}
\expandafter\def\csname GW230927_153832_PYCBCIFAR\endcsname{\reviewed{\ensuremath{1.0 \times 10^{5}}}}
\expandafter\def\csname GW230928_215827_PYCBCIFAR\endcsname{\reviewed{\ensuremath{1.7 \times 10^{3}}}}
\expandafter\def\csname GW230930_110730_PYCBCIFAR\endcsname{\reviewed{\ensuremath{10}}}
\expandafter\def\csname GW231001_140220_PYCBCIFAR\endcsname{\reviewed{\ensuremath{4.7 \times 10^{3}}}}
\expandafter\def\csname GW231002_143916_PYCBCIFAR\endcsname{\reviewed{\ensuremath{0.0023}}}
\expandafter\def\csname GW231004_232346_PYCBCIFAR\endcsname{\reviewed{\text{--}}}
\expandafter\def\csname GW231005_021030_PYCBCIFAR\endcsname{\reviewed{\ensuremath{44}}}
\expandafter\def\csname GW231005_091549_PYCBCIFAR\endcsname{\reviewed{\ensuremath{1.7}}}
\expandafter\def\csname GW231005_144455_PYCBCIFAR\endcsname{\reviewed{\ensuremath{0.074}}}
\expandafter\def\csname GW231007_134720_PYCBCIFAR\endcsname{\reviewed{\text{--}}}
\expandafter\def\csname GW231008_142521_PYCBCIFAR\endcsname{\reviewed{\ensuremath{59}}}
\expandafter\def\csname GW231013_135504_PYCBCIFAR\endcsname{\reviewed{\ensuremath{0.067}}}
\expandafter\def\csname GW231014_040532_PYCBCIFAR\endcsname{\reviewed{\ensuremath{1.8}}}
\expandafter\def\csname GW231018_233037_PYCBCIFAR\endcsname{\reviewed{\ensuremath{0.024}}}
\expandafter\def\csname GW231020_142947_PYCBCIFAR\endcsname{\reviewed{\ensuremath{1.0 \times 10^{5}}}}
\expandafter\def\csname GW231024_023603_PYCBCIFAR\endcsname{\reviewed{\text{--}}}
\expandafter\def\csname GW231025_142306_PYCBCIFAR\endcsname{\reviewed{\text{--}}}
\expandafter\def\csname GW231026_130704_PYCBCIFAR\endcsname{\reviewed{\ensuremath{1.3}}}
\expandafter\def\csname GW231028_153006_PYCBCIFAR\endcsname{\reviewed{\ensuremath{1.0 \times 10^{5}}}}
\expandafter\def\csname GW231029_111508_PYCBCIFAR\endcsname{\reviewed{\text{--}}}
\expandafter\def\csname GW231102_052214_PYCBCIFAR\endcsname{\reviewed{\text{--}}}
\expandafter\def\csname GW231102_071736_PYCBCIFAR\endcsname{\reviewed{\ensuremath{1.0 \times 10^{5}}}}
\expandafter\def\csname GW231102_232433_PYCBCIFAR\endcsname{\reviewed{\text{--}}}
\expandafter\def\csname GW231104_133418_PYCBCIFAR\endcsname{\reviewed{\ensuremath{1.0 \times 10^{5}}}}
\expandafter\def\csname GW231108_125142_PYCBCIFAR\endcsname{\reviewed{\ensuremath{1.0 \times 10^{5}}}}
\expandafter\def\csname GW231110_040320_PYCBCIFAR\endcsname{\reviewed{\ensuremath{1.0 \times 10^{5}}}}
\expandafter\def\csname GW231113_062050_PYCBCIFAR\endcsname{\reviewed{\ensuremath{0.0059}}}
\expandafter\def\csname GW231113_112825_PYCBCIFAR\endcsname{\reviewed{\text{--}}}
\expandafter\def\csname GW231113_122623_PYCBCIFAR\endcsname{\reviewed{\ensuremath{16}}}
\expandafter\def\csname GW231113_150041_PYCBCIFAR\endcsname{\reviewed{\ensuremath{2.0}}}
\expandafter\def\csname GW231113_200417_PYCBCIFAR\endcsname{\reviewed{\ensuremath{3.7 \times 10^{4}}}}
\expandafter\def\csname GW231114_043211_PYCBCIFAR\endcsname{\reviewed{\ensuremath{1.6 \times 10^{3}}}}
\expandafter\def\csname GW231118_005626_PYCBCIFAR\endcsname{\reviewed{\ensuremath{9.5 \times 10^{4}}}}
\expandafter\def\csname GW231118_071402_PYCBCIFAR\endcsname{\reviewed{\ensuremath{4.6 \times 10^{3}}}}
\expandafter\def\csname GW231118_090602_PYCBCIFAR\endcsname{\reviewed{\ensuremath{9.9 \times 10^{4}}}}
\expandafter\def\csname GW231119_075248_PYCBCIFAR\endcsname{\reviewed{\ensuremath{350}}}
\expandafter\def\csname GW231120_022103_PYCBCIFAR\endcsname{\reviewed{\ensuremath{0.61}}}
\expandafter\def\csname GW231123_135430_PYCBCIFAR\endcsname{\reviewed{\ensuremath{500}}}
\expandafter\def\csname GW231126_010928_PYCBCIFAR\endcsname{\reviewed{\ensuremath{0.48}}}
\expandafter\def\csname GW231127_061546_PYCBCIFAR\endcsname{\reviewed{\ensuremath{0.0071}}}
\expandafter\def\csname GW231127_165300_PYCBCIFAR\endcsname{\reviewed{\ensuremath{4.3}}}
\expandafter\def\csname GW231129_081745_PYCBCIFAR\endcsname{\reviewed{\ensuremath{2.9}}}
\expandafter\def\csname GW231204_090648_PYCBCIFAR\endcsname{\reviewed{\text{--}}}
\expandafter\def\csname GW231206_010629_PYCBCIFAR\endcsname{\reviewed{\ensuremath{0.032}}}
\expandafter\def\csname GW231206_233134_PYCBCIFAR\endcsname{\reviewed{\ensuremath{6.2 \times 10^{4}}}}
\expandafter\def\csname GW231206_233901_PYCBCIFAR\endcsname{\reviewed{\ensuremath{6.2 \times 10^{4}}}}
\expandafter\def\csname GW231213_111417_PYCBCIFAR\endcsname{\reviewed{\ensuremath{2.0 \times 10^{4}}}}
\expandafter\def\csname GW231220_173406_PYCBCIFAR\endcsname{\reviewed{\ensuremath{0.33}}}
\expandafter\def\csname GW231221_135041_PYCBCIFAR\endcsname{\reviewed{\ensuremath{0.0091}}}
\expandafter\def\csname GW231223_032836_PYCBCIFAR\endcsname{\reviewed{\ensuremath{2.3 \times 10^{3}}}}
\expandafter\def\csname GW231223_075055_PYCBCIFAR\endcsname{\reviewed{\ensuremath{4.3}}}
\expandafter\def\csname GW231223_202619_PYCBCIFAR\endcsname{\reviewed{\ensuremath{510}}}
\expandafter\def\csname GW231224_024321_PYCBCIFAR\endcsname{\reviewed{\ensuremath{1.0 \times 10^{5}}}}
\expandafter\def\csname GW231226_101520_PYCBCIFAR\endcsname{\reviewed{\ensuremath{1.0 \times 10^{5}}}}
\expandafter\def\csname GW231230_170116_PYCBCIFAR\endcsname{\reviewed{\text{--}}}
\expandafter\def\csname GW231231_120147_PYCBCIFAR\endcsname{\reviewed{\ensuremath{0.50}}}
\expandafter\def\csname GW231231_154016_PYCBCIFAR\endcsname{\reviewed{\ensuremath{1.0 \times 10^{3}}}}
\expandafter\def\csname GW240104_164932_PYCBCIFAR\endcsname{\reviewed{\ensuremath{24}}}
\expandafter\def\csname GW240105_151143_PYCBCIFAR\endcsname{\reviewed{\ensuremath{0.30}}}
\expandafter\def\csname GW240107_013215_PYCBCIFAR\endcsname{\reviewed{\ensuremath{110}}}
\expandafter\def\csname GW240109_050431_PYCBCIFAR\endcsname{\reviewed{\ensuremath{1.0 \times 10^{3}}}}

\expandafter\def\csname GW230517_044807_PYCBCSNR\endcsname{\reviewed{\text{--}}}
\expandafter\def\csname GW230518_125908_PYCBCSNR\endcsname{\reviewed{\ensuremath{13.6}}}
\expandafter\def\csname GW230528_145129_PYCBCSNR\endcsname{\reviewed{\text{--}}}
\expandafter\def\csname GW230529_181500_PYCBCSNR\endcsname{\reviewed{\ensuremath{11.7}}}
\expandafter\def\csname GW230531_141100_PYCBCSNR\endcsname{\reviewed{\ensuremath{8.0}}}
\expandafter\def\csname GW230601_224134_PYCBCSNR\endcsname{\reviewed{\ensuremath{12.2}}}
\expandafter\def\csname GW230603_174756_PYCBCSNR\endcsname{\reviewed{\ensuremath{7.9}}}
\expandafter\def\csname GW230605_065343_PYCBCSNR\endcsname{\reviewed{\ensuremath{11.4}}}
\expandafter\def\csname GW230606_004305_PYCBCSNR\endcsname{\reviewed{\ensuremath{10.7}}}
\expandafter\def\csname GW230606_024545_PYCBCSNR\endcsname{\reviewed{\ensuremath{7.5}}}
\expandafter\def\csname GW230606_065320_PYCBCSNR\endcsname{\reviewed{\text{--}}}
\expandafter\def\csname GW230608_205047_PYCBCSNR\endcsname{\reviewed{\text{--}}}
\expandafter\def\csname GW230609_010824_PYCBCSNR\endcsname{\reviewed{\ensuremath{7.7}}}
\expandafter\def\csname GW230609_064958_PYCBCSNR\endcsname{\reviewed{\ensuremath{9.6}}}
\expandafter\def\csname GW230610_061439_PYCBCSNR\endcsname{\reviewed{\text{--}}}
\expandafter\def\csname GW230615_160825_PYCBCSNR\endcsname{\reviewed{\text{--}}}
\expandafter\def\csname GW230618_102550_PYCBCSNR\endcsname{\reviewed{\ensuremath{7.6}}}
\expandafter\def\csname GW230624_113103_PYCBCSNR\endcsname{\reviewed{\ensuremath{10.2}}}
\expandafter\def\csname GW230624_214944_PYCBCSNR\endcsname{\reviewed{\ensuremath{10.6}}}
\expandafter\def\csname GW230625_211655_PYCBCSNR\endcsname{\reviewed{\ensuremath{7.9}}}
\expandafter\def\csname GW230627_015337_PYCBCSNR\endcsname{\reviewed{\ensuremath{28.7}}}
\expandafter\def\csname GW230628_231200_PYCBCSNR\endcsname{\reviewed{\ensuremath{15.9}}}
\expandafter\def\csname GW230630_070659_PYCBCSNR\endcsname{\reviewed{\text{--}}}
\expandafter\def\csname GW230630_125806_PYCBCSNR\endcsname{\reviewed{\ensuremath{8.1}}}
\expandafter\def\csname GW230630_234532_PYCBCSNR\endcsname{\reviewed{\ensuremath{9.8}}}
\expandafter\def\csname GW230702_162025_PYCBCSNR\endcsname{\reviewed{\text{--}}}
\expandafter\def\csname GW230702_185453_PYCBCSNR\endcsname{\reviewed{\ensuremath{9.2}}}
\expandafter\def\csname GW230704_021211_PYCBCSNR\endcsname{\reviewed{\ensuremath{9.2}}}
\expandafter\def\csname GW230704_212616_PYCBCSNR\endcsname{\reviewed{\text{--}}}
\expandafter\def\csname GW230706_104333_PYCBCSNR\endcsname{\reviewed{\ensuremath{8.8}}}
\expandafter\def\csname GW230707_124047_PYCBCSNR\endcsname{\reviewed{\ensuremath{10.5}}}
\expandafter\def\csname GW230708_053705_PYCBCSNR\endcsname{\reviewed{\ensuremath{8.9}}}
\expandafter\def\csname GW230708_071859_PYCBCSNR\endcsname{\reviewed{\ensuremath{7.0}}}
\expandafter\def\csname GW230708_230935_PYCBCSNR\endcsname{\reviewed{\ensuremath{9.4}}}
\expandafter\def\csname GW230709_063445_PYCBCSNR\endcsname{\reviewed{\ensuremath{7.5}}}
\expandafter\def\csname GW230709_122727_PYCBCSNR\endcsname{\reviewed{\ensuremath{10.0}}}
\expandafter\def\csname GW230712_090405_PYCBCSNR\endcsname{\reviewed{\ensuremath{8.2}}}
\expandafter\def\csname GW230717_102139_PYCBCSNR\endcsname{\reviewed{\ensuremath{8.3}}}
\expandafter\def\csname GW230721_222634_PYCBCSNR\endcsname{\reviewed{\text{--}}}
\expandafter\def\csname GW230723_084820_PYCBCSNR\endcsname{\reviewed{\text{--}}}
\expandafter\def\csname GW230723_101834_PYCBCSNR\endcsname{\reviewed{\ensuremath{10.1}}}
\expandafter\def\csname GW230726_002940_PYCBCSNR\endcsname{\reviewed{\ensuremath{10.0}}}
\expandafter\def\csname GW230728_083628_PYCBCSNR\endcsname{\reviewed{\text{--}}}
\expandafter\def\csname GW230729_082317_PYCBCSNR\endcsname{\reviewed{\ensuremath{9.4}}}
\expandafter\def\csname GW230731_215307_PYCBCSNR\endcsname{\reviewed{\ensuremath{11.9}}}
\expandafter\def\csname GW230803_033412_PYCBCSNR\endcsname{\reviewed{\ensuremath{8.2}}}
\expandafter\def\csname GW230805_034249_PYCBCSNR\endcsname{\reviewed{\ensuremath{9.4}}}
\expandafter\def\csname GW230806_204041_PYCBCSNR\endcsname{\reviewed{\ensuremath{9.1}}}
\expandafter\def\csname GW230807_205045_PYCBCSNR\endcsname{\reviewed{\text{--}}}
\expandafter\def\csname GW230811_032116_PYCBCSNR\endcsname{\reviewed{\ensuremath{12.4}}}
\expandafter\def\csname GW230814_061920_PYCBCSNR\endcsname{\reviewed{\ensuremath{9.6}}}
\expandafter\def\csname GW230814_230901_PYCBCSNR\endcsname{\reviewed{\ensuremath{43.0}}}
\expandafter\def\csname GW230817_212349_PYCBCSNR\endcsname{\reviewed{\ensuremath{7.8}}}
\expandafter\def\csname GW230819_171910_PYCBCSNR\endcsname{\reviewed{\ensuremath{8.9}}}
\expandafter\def\csname GW230820_212515_PYCBCSNR\endcsname{\reviewed{\ensuremath{9.0}}}
\expandafter\def\csname GW230822_230337_PYCBCSNR\endcsname{\reviewed{\ensuremath{8.0}}}
\expandafter\def\csname GW230823_142524_PYCBCSNR\endcsname{\reviewed{\ensuremath{8.6}}}
\expandafter\def\csname GW230824_033047_PYCBCSNR\endcsname{\reviewed{\ensuremath{10.7}}}
\expandafter\def\csname GW230824_135331_PYCBCSNR\endcsname{\reviewed{\text{--}}}
\expandafter\def\csname GW230825_041334_PYCBCSNR\endcsname{\reviewed{\ensuremath{8.7}}}
\expandafter\def\csname GW230830_064744_PYCBCSNR\endcsname{\reviewed{\text{--}}}
\expandafter\def\csname GW230831_015414_PYCBCSNR\endcsname{\reviewed{\ensuremath{8.5}}}
\expandafter\def\csname GW230831_134621_PYCBCSNR\endcsname{\reviewed{\ensuremath{8.5}}}
\expandafter\def\csname GW230902_122814_PYCBCSNR\endcsname{\reviewed{\text{--}}}
\expandafter\def\csname GW230902_150325_PYCBCSNR\endcsname{\reviewed{\text{--}}}
\expandafter\def\csname GW230902_172430_PYCBCSNR\endcsname{\reviewed{\ensuremath{8.5}}}
\expandafter\def\csname GW230902_224555_PYCBCSNR\endcsname{\reviewed{\ensuremath{7.5}}}
\expandafter\def\csname GW230904_051013_PYCBCSNR\endcsname{\reviewed{\ensuremath{10.2}}}
\expandafter\def\csname GW230904_152545_PYCBCSNR\endcsname{\reviewed{\ensuremath{9.0}}}
\expandafter\def\csname GW230911_195324_PYCBCSNR\endcsname{\reviewed{\ensuremath{11.1}}}
\expandafter\def\csname GW230914_111401_PYCBCSNR\endcsname{\reviewed{\ensuremath{16.0}}}
\expandafter\def\csname GW230919_215712_PYCBCSNR\endcsname{\reviewed{\ensuremath{16.5}}}
\expandafter\def\csname GW230920_064709_PYCBCSNR\endcsname{\reviewed{\ensuremath{9.2}}}
\expandafter\def\csname GW230920_071124_PYCBCSNR\endcsname{\reviewed{\ensuremath{9.6}}}
\expandafter\def\csname GW230922_020344_PYCBCSNR\endcsname{\reviewed{\ensuremath{11.9}}}
\expandafter\def\csname GW230922_040658_PYCBCSNR\endcsname{\reviewed{\ensuremath{11.6}}}
\expandafter\def\csname GW230924_124453_PYCBCSNR\endcsname{\reviewed{\ensuremath{13.0}}}
\expandafter\def\csname GW230925_143957_PYCBCSNR\endcsname{\reviewed{\text{--}}}
\expandafter\def\csname GW230927_043729_PYCBCSNR\endcsname{\reviewed{\ensuremath{11.1}}}
\expandafter\def\csname GW230927_153832_PYCBCSNR\endcsname{\reviewed{\ensuremath{19.6}}}
\expandafter\def\csname GW230928_215827_PYCBCSNR\endcsname{\reviewed{\ensuremath{9.5}}}
\expandafter\def\csname GW230930_110730_PYCBCSNR\endcsname{\reviewed{\ensuremath{8.3}}}
\expandafter\def\csname GW231001_140220_PYCBCSNR\endcsname{\reviewed{\ensuremath{9.9}}}
\expandafter\def\csname GW231002_143916_PYCBCSNR\endcsname{\reviewed{\ensuremath{8.7}}}
\expandafter\def\csname GW231004_232346_PYCBCSNR\endcsname{\reviewed{\text{--}}}
\expandafter\def\csname GW231005_021030_PYCBCSNR\endcsname{\reviewed{\ensuremath{9.8}}}
\expandafter\def\csname GW231005_091549_PYCBCSNR\endcsname{\reviewed{\ensuremath{8.5}}}
\expandafter\def\csname GW231005_144455_PYCBCSNR\endcsname{\reviewed{\ensuremath{7.3}}}
\expandafter\def\csname GW231007_134720_PYCBCSNR\endcsname{\reviewed{\text{--}}}
\expandafter\def\csname GW231008_142521_PYCBCSNR\endcsname{\reviewed{\ensuremath{8.7}}}
\expandafter\def\csname GW231013_135504_PYCBCSNR\endcsname{\reviewed{\ensuremath{8.4}}}
\expandafter\def\csname GW231014_040532_PYCBCSNR\endcsname{\reviewed{\ensuremath{8.7}}}
\expandafter\def\csname GW231018_233037_PYCBCSNR\endcsname{\reviewed{\ensuremath{8.6}}}
\expandafter\def\csname GW231020_142947_PYCBCSNR\endcsname{\reviewed{\ensuremath{11.8}}}
\expandafter\def\csname GW231024_023603_PYCBCSNR\endcsname{\reviewed{\text{--}}}
\expandafter\def\csname GW231025_142306_PYCBCSNR\endcsname{\reviewed{\text{--}}}
\expandafter\def\csname GW231026_130704_PYCBCSNR\endcsname{\reviewed{\ensuremath{8.1}}}
\expandafter\def\csname GW231028_153006_PYCBCSNR\endcsname{\reviewed{\ensuremath{21.9}}}
\expandafter\def\csname GW231029_111508_PYCBCSNR\endcsname{\reviewed{\text{--}}}
\expandafter\def\csname GW231102_052214_PYCBCSNR\endcsname{\reviewed{\text{--}}}
\expandafter\def\csname GW231102_071736_PYCBCSNR\endcsname{\reviewed{\ensuremath{13.4}}}
\expandafter\def\csname GW231102_232433_PYCBCSNR\endcsname{\reviewed{\text{--}}}
\expandafter\def\csname GW231104_133418_PYCBCSNR\endcsname{\reviewed{\ensuremath{11.8}}}
\expandafter\def\csname GW231108_125142_PYCBCSNR\endcsname{\reviewed{\ensuremath{12.3}}}
\expandafter\def\csname GW231110_040320_PYCBCSNR\endcsname{\reviewed{\ensuremath{11.1}}}
\expandafter\def\csname GW231113_062050_PYCBCSNR\endcsname{\reviewed{\ensuremath{7.7}}}
\expandafter\def\csname GW231113_112825_PYCBCSNR\endcsname{\reviewed{\text{--}}}
\expandafter\def\csname GW231113_122623_PYCBCSNR\endcsname{\reviewed{\ensuremath{8.6}}}
\expandafter\def\csname GW231113_150041_PYCBCSNR\endcsname{\reviewed{\ensuremath{7.9}}}
\expandafter\def\csname GW231113_200417_PYCBCSNR\endcsname{\reviewed{\ensuremath{10.5}}}
\expandafter\def\csname GW231114_043211_PYCBCSNR\endcsname{\reviewed{\ensuremath{9.6}}}
\expandafter\def\csname GW231118_005626_PYCBCSNR\endcsname{\reviewed{\ensuremath{10.5}}}
\expandafter\def\csname GW231118_071402_PYCBCSNR\endcsname{\reviewed{\ensuremath{9.2}}}
\expandafter\def\csname GW231118_090602_PYCBCSNR\endcsname{\reviewed{\ensuremath{10.8}}}
\expandafter\def\csname GW231119_075248_PYCBCSNR\endcsname{\reviewed{\ensuremath{8.3}}}
\expandafter\def\csname GW231120_022103_PYCBCSNR\endcsname{\reviewed{\ensuremath{9.6}}}
\expandafter\def\csname GW231123_135430_PYCBCSNR\endcsname{\reviewed{\ensuremath{19.9}}}
\expandafter\def\csname GW231126_010928_PYCBCSNR\endcsname{\reviewed{\ensuremath{8.6}}}
\expandafter\def\csname GW231127_061546_PYCBCSNR\endcsname{\reviewed{\ensuremath{7.4}}}
\expandafter\def\csname GW231127_165300_PYCBCSNR\endcsname{\reviewed{\ensuremath{9.6}}}
\expandafter\def\csname GW231129_081745_PYCBCSNR\endcsname{\reviewed{\ensuremath{8.5}}}
\expandafter\def\csname GW231204_090648_PYCBCSNR\endcsname{\reviewed{\text{--}}}
\expandafter\def\csname GW231206_010629_PYCBCSNR\endcsname{\reviewed{\ensuremath{7.6}}}
\expandafter\def\csname GW231206_233134_PYCBCSNR\endcsname{\reviewed{\ensuremath{11.5}}}
\expandafter\def\csname GW231206_233901_PYCBCSNR\endcsname{\reviewed{\ensuremath{21.0}}}
\expandafter\def\csname GW231213_111417_PYCBCSNR\endcsname{\reviewed{\ensuremath{10.1}}}
\expandafter\def\csname GW231220_173406_PYCBCSNR\endcsname{\reviewed{\ensuremath{7.4}}}
\expandafter\def\csname GW231221_135041_PYCBCSNR\endcsname{\reviewed{\ensuremath{8.3}}}
\expandafter\def\csname GW231223_032836_PYCBCSNR\endcsname{\reviewed{\ensuremath{9.0}}}
\expandafter\def\csname GW231223_075055_PYCBCSNR\endcsname{\reviewed{\ensuremath{9.4}}}
\expandafter\def\csname GW231223_202619_PYCBCSNR\endcsname{\reviewed{\ensuremath{10.0}}}
\expandafter\def\csname GW231224_024321_PYCBCSNR\endcsname{\reviewed{\ensuremath{13.3}}}
\expandafter\def\csname GW231226_101520_PYCBCSNR\endcsname{\reviewed{\ensuremath{33.2}}}
\expandafter\def\csname GW231230_170116_PYCBCSNR\endcsname{\reviewed{\text{--}}}
\expandafter\def\csname GW231231_120147_PYCBCSNR\endcsname{\reviewed{\ensuremath{9.2}}}
\expandafter\def\csname GW231231_154016_PYCBCSNR\endcsname{\reviewed{\ensuremath{13.4}}}
\expandafter\def\csname GW240104_164932_PYCBCSNR\endcsname{\reviewed{\ensuremath{12.2}}}
\expandafter\def\csname GW240105_151143_PYCBCSNR\endcsname{\reviewed{\ensuremath{25.9}}}
\expandafter\def\csname GW240107_013215_PYCBCSNR\endcsname{\reviewed{\ensuremath{9.1}}}
\expandafter\def\csname GW240109_050431_PYCBCSNR\endcsname{\reviewed{\ensuremath{10.0}}}

\expandafter\def\csname GW230517_044807_PYCBCLIVINGSTONSNR\endcsname{\reviewed{\text{--}}}
\expandafter\def\csname GW230518_125908_PYCBCLIVINGSTONSNR\endcsname{\reviewed{\ensuremath{9.0}}}
\expandafter\def\csname GW230528_145129_PYCBCLIVINGSTONSNR\endcsname{\reviewed{\text{--}}}
\expandafter\def\csname GW230529_181500_PYCBCLIVINGSTONSNR\endcsname{\reviewed{\ensuremath{11.7}}}
\expandafter\def\csname GW230531_141100_PYCBCLIVINGSTONSNR\endcsname{\reviewed{\ensuremath{8.0}}}
\expandafter\def\csname GW230601_224134_PYCBCLIVINGSTONSNR\endcsname{\reviewed{\ensuremath{8.5}}}
\expandafter\def\csname GW230603_174756_PYCBCLIVINGSTONSNR\endcsname{\reviewed{\ensuremath{5.6}}}
\expandafter\def\csname GW230605_065343_PYCBCLIVINGSTONSNR\endcsname{\reviewed{\ensuremath{8.8}}}
\expandafter\def\csname GW230606_004305_PYCBCLIVINGSTONSNR\endcsname{\reviewed{\ensuremath{5.2}}}
\expandafter\def\csname GW230606_024545_PYCBCLIVINGSTONSNR\endcsname{\reviewed{\ensuremath{5.4}}}
\expandafter\def\csname GW230606_065320_PYCBCLIVINGSTONSNR\endcsname{\reviewed{\text{--}}}
\expandafter\def\csname GW230608_205047_PYCBCLIVINGSTONSNR\endcsname{\reviewed{\text{--}}}
\expandafter\def\csname GW230609_010824_PYCBCLIVINGSTONSNR\endcsname{\reviewed{\ensuremath{5.4}}}
\expandafter\def\csname GW230609_064958_PYCBCLIVINGSTONSNR\endcsname{\reviewed{\ensuremath{7.7}}}
\expandafter\def\csname GW230610_061439_PYCBCLIVINGSTONSNR\endcsname{\reviewed{\text{--}}}
\expandafter\def\csname GW230615_160825_PYCBCLIVINGSTONSNR\endcsname{\reviewed{\text{--}}}
\expandafter\def\csname GW230618_102550_PYCBCLIVINGSTONSNR\endcsname{\reviewed{\ensuremath{6.3}}}
\expandafter\def\csname GW230624_113103_PYCBCLIVINGSTONSNR\endcsname{\reviewed{\ensuremath{6.1}}}
\expandafter\def\csname GW230624_214944_PYCBCLIVINGSTONSNR\endcsname{\reviewed{\text{--}}}
\expandafter\def\csname GW230625_211655_PYCBCLIVINGSTONSNR\endcsname{\reviewed{\ensuremath{5.5}}}
\expandafter\def\csname GW230627_015337_PYCBCLIVINGSTONSNR\endcsname{\reviewed{\ensuremath{18.4}}}
\expandafter\def\csname GW230628_231200_PYCBCLIVINGSTONSNR\endcsname{\reviewed{\ensuremath{9.4}}}
\expandafter\def\csname GW230630_070659_PYCBCLIVINGSTONSNR\endcsname{\reviewed{\text{--}}}
\expandafter\def\csname GW230630_125806_PYCBCLIVINGSTONSNR\endcsname{\reviewed{\ensuremath{6.2}}}
\expandafter\def\csname GW230630_234532_PYCBCLIVINGSTONSNR\endcsname{\reviewed{\ensuremath{6.6}}}
\expandafter\def\csname GW230702_162025_PYCBCLIVINGSTONSNR\endcsname{\reviewed{\text{--}}}
\expandafter\def\csname GW230702_185453_PYCBCLIVINGSTONSNR\endcsname{\reviewed{\ensuremath{7.3}}}
\expandafter\def\csname GW230704_021211_PYCBCLIVINGSTONSNR\endcsname{\reviewed{\ensuremath{7.6}}}
\expandafter\def\csname GW230704_212616_PYCBCLIVINGSTONSNR\endcsname{\reviewed{\text{--}}}
\expandafter\def\csname GW230706_104333_PYCBCLIVINGSTONSNR\endcsname{\reviewed{\ensuremath{6.6}}}
\expandafter\def\csname GW230707_124047_PYCBCLIVINGSTONSNR\endcsname{\reviewed{\ensuremath{8.4}}}
\expandafter\def\csname GW230708_053705_PYCBCLIVINGSTONSNR\endcsname{\reviewed{\ensuremath{5.4}}}
\expandafter\def\csname GW230708_071859_PYCBCLIVINGSTONSNR\endcsname{\reviewed{\ensuremath{5.0}}}
\expandafter\def\csname GW230708_230935_PYCBCLIVINGSTONSNR\endcsname{\reviewed{\ensuremath{5.8}}}
\expandafter\def\csname GW230709_063445_PYCBCLIVINGSTONSNR\endcsname{\reviewed{\ensuremath{5.6}}}
\expandafter\def\csname GW230709_122727_PYCBCLIVINGSTONSNR\endcsname{\reviewed{\ensuremath{7.3}}}
\expandafter\def\csname GW230712_090405_PYCBCLIVINGSTONSNR\endcsname{\reviewed{\ensuremath{6.9}}}
\expandafter\def\csname GW230717_102139_PYCBCLIVINGSTONSNR\endcsname{\reviewed{\ensuremath{6.7}}}
\expandafter\def\csname GW230721_222634_PYCBCLIVINGSTONSNR\endcsname{\reviewed{\text{--}}}
\expandafter\def\csname GW230723_084820_PYCBCLIVINGSTONSNR\endcsname{\reviewed{\text{--}}}
\expandafter\def\csname GW230723_101834_PYCBCLIVINGSTONSNR\endcsname{\reviewed{\ensuremath{6.6}}}
\expandafter\def\csname GW230726_002940_PYCBCLIVINGSTONSNR\endcsname{\reviewed{\ensuremath{10.0}}}
\expandafter\def\csname GW230728_083628_PYCBCLIVINGSTONSNR\endcsname{\reviewed{\text{--}}}
\expandafter\def\csname GW230729_082317_PYCBCLIVINGSTONSNR\endcsname{\reviewed{\ensuremath{6.3}}}
\expandafter\def\csname GW230731_215307_PYCBCLIVINGSTONSNR\endcsname{\reviewed{\ensuremath{8.8}}}
\expandafter\def\csname GW230803_033412_PYCBCLIVINGSTONSNR\endcsname{\reviewed{\ensuremath{5.5}}}
\expandafter\def\csname GW230805_034249_PYCBCLIVINGSTONSNR\endcsname{\reviewed{\ensuremath{7.1}}}
\expandafter\def\csname GW230806_204041_PYCBCLIVINGSTONSNR\endcsname{\reviewed{\ensuremath{5.9}}}
\expandafter\def\csname GW230807_205045_PYCBCLIVINGSTONSNR\endcsname{\reviewed{\text{--}}}
\expandafter\def\csname GW230811_032116_PYCBCLIVINGSTONSNR\endcsname{\reviewed{\ensuremath{10.6}}}
\expandafter\def\csname GW230814_061920_PYCBCLIVINGSTONSNR\endcsname{\reviewed{\ensuremath{6.4}}}
\expandafter\def\csname GW230814_230901_PYCBCLIVINGSTONSNR\endcsname{\reviewed{\ensuremath{43.0}}}
\expandafter\def\csname GW230817_212349_PYCBCLIVINGSTONSNR\endcsname{\reviewed{\ensuremath{5.4}}}
\expandafter\def\csname GW230819_171910_PYCBCLIVINGSTONSNR\endcsname{\reviewed{\ensuremath{5.7}}}
\expandafter\def\csname GW230820_212515_PYCBCLIVINGSTONSNR\endcsname{\reviewed{\ensuremath{5.1}}}
\expandafter\def\csname GW230822_230337_PYCBCLIVINGSTONSNR\endcsname{\reviewed{\ensuremath{6.8}}}
\expandafter\def\csname GW230823_142524_PYCBCLIVINGSTONSNR\endcsname{\reviewed{\ensuremath{4.8}}}
\expandafter\def\csname GW230824_033047_PYCBCLIVINGSTONSNR\endcsname{\reviewed{\ensuremath{8.4}}}
\expandafter\def\csname GW230824_135331_PYCBCLIVINGSTONSNR\endcsname{\reviewed{\text{--}}}
\expandafter\def\csname GW230825_041334_PYCBCLIVINGSTONSNR\endcsname{\reviewed{\ensuremath{5.2}}}
\expandafter\def\csname GW230830_064744_PYCBCLIVINGSTONSNR\endcsname{\reviewed{\text{--}}}
\expandafter\def\csname GW230831_015414_PYCBCLIVINGSTONSNR\endcsname{\reviewed{\ensuremath{5.4}}}
\expandafter\def\csname GW230831_134621_PYCBCLIVINGSTONSNR\endcsname{\reviewed{\ensuremath{6.5}}}
\expandafter\def\csname GW230902_122814_PYCBCLIVINGSTONSNR\endcsname{\reviewed{\text{--}}}
\expandafter\def\csname GW230902_150325_PYCBCLIVINGSTONSNR\endcsname{\reviewed{\text{--}}}
\expandafter\def\csname GW230902_172430_PYCBCLIVINGSTONSNR\endcsname{\reviewed{\ensuremath{6.0}}}
\expandafter\def\csname GW230902_224555_PYCBCLIVINGSTONSNR\endcsname{\reviewed{\ensuremath{4.1}}}
\expandafter\def\csname GW230904_051013_PYCBCLIVINGSTONSNR\endcsname{\reviewed{\ensuremath{8.1}}}
\expandafter\def\csname GW230904_152545_PYCBCLIVINGSTONSNR\endcsname{\reviewed{\ensuremath{7.0}}}
\expandafter\def\csname GW230911_195324_PYCBCLIVINGSTONSNR\endcsname{\reviewed{\text{--}}}
\expandafter\def\csname GW230914_111401_PYCBCLIVINGSTONSNR\endcsname{\reviewed{\ensuremath{12.2}}}
\expandafter\def\csname GW230919_215712_PYCBCLIVINGSTONSNR\endcsname{\reviewed{\ensuremath{11.8}}}
\expandafter\def\csname GW230920_064709_PYCBCLIVINGSTONSNR\endcsname{\reviewed{\ensuremath{5.2}}}
\expandafter\def\csname GW230920_071124_PYCBCLIVINGSTONSNR\endcsname{\reviewed{\ensuremath{6.6}}}
\expandafter\def\csname GW230922_020344_PYCBCLIVINGSTONSNR\endcsname{\reviewed{\ensuremath{10.0}}}
\expandafter\def\csname GW230922_040658_PYCBCLIVINGSTONSNR\endcsname{\reviewed{\ensuremath{8.3}}}
\expandafter\def\csname GW230924_124453_PYCBCLIVINGSTONSNR\endcsname{\reviewed{\ensuremath{8.8}}}
\expandafter\def\csname GW230925_143957_PYCBCLIVINGSTONSNR\endcsname{\reviewed{\text{--}}}
\expandafter\def\csname GW230927_043729_PYCBCLIVINGSTONSNR\endcsname{\reviewed{\ensuremath{6.9}}}
\expandafter\def\csname GW230927_153832_PYCBCLIVINGSTONSNR\endcsname{\reviewed{\ensuremath{15.8}}}
\expandafter\def\csname GW230928_215827_PYCBCLIVINGSTONSNR\endcsname{\reviewed{\ensuremath{6.8}}}
\expandafter\def\csname GW230930_110730_PYCBCLIVINGSTONSNR\endcsname{\reviewed{\ensuremath{5.7}}}
\expandafter\def\csname GW231001_140220_PYCBCLIVINGSTONSNR\endcsname{\reviewed{\ensuremath{6.7}}}
\expandafter\def\csname GW231002_143916_PYCBCLIVINGSTONSNR\endcsname{\reviewed{\ensuremath{7.0}}}
\expandafter\def\csname GW231004_232346_PYCBCLIVINGSTONSNR\endcsname{\reviewed{\text{--}}}
\expandafter\def\csname GW231005_021030_PYCBCLIVINGSTONSNR\endcsname{\reviewed{\ensuremath{7.3}}}
\expandafter\def\csname GW231005_091549_PYCBCLIVINGSTONSNR\endcsname{\reviewed{\ensuremath{5.9}}}
\expandafter\def\csname GW231005_144455_PYCBCLIVINGSTONSNR\endcsname{\reviewed{\ensuremath{5.2}}}
\expandafter\def\csname GW231007_134720_PYCBCLIVINGSTONSNR\endcsname{\reviewed{\text{--}}}
\expandafter\def\csname GW231008_142521_PYCBCLIVINGSTONSNR\endcsname{\reviewed{\ensuremath{6.2}}}
\expandafter\def\csname GW231013_135504_PYCBCLIVINGSTONSNR\endcsname{\reviewed{\ensuremath{6.3}}}
\expandafter\def\csname GW231014_040532_PYCBCLIVINGSTONSNR\endcsname{\reviewed{\ensuremath{6.1}}}
\expandafter\def\csname GW231018_233037_PYCBCLIVINGSTONSNR\endcsname{\reviewed{\ensuremath{7.0}}}
\expandafter\def\csname GW231020_142947_PYCBCLIVINGSTONSNR\endcsname{\reviewed{\ensuremath{6.5}}}
\expandafter\def\csname GW231024_023603_PYCBCLIVINGSTONSNR\endcsname{\reviewed{\text{--}}}
\expandafter\def\csname GW231025_142306_PYCBCLIVINGSTONSNR\endcsname{\reviewed{\text{--}}}
\expandafter\def\csname GW231026_130704_PYCBCLIVINGSTONSNR\endcsname{\reviewed{\ensuremath{5.6}}}
\expandafter\def\csname GW231028_153006_PYCBCLIVINGSTONSNR\endcsname{\reviewed{\ensuremath{18.4}}}
\expandafter\def\csname GW231029_111508_PYCBCLIVINGSTONSNR\endcsname{\reviewed{\text{--}}}
\expandafter\def\csname GW231102_052214_PYCBCLIVINGSTONSNR\endcsname{\reviewed{\text{--}}}
\expandafter\def\csname GW231102_071736_PYCBCLIVINGSTONSNR\endcsname{\reviewed{\ensuremath{10.1}}}
\expandafter\def\csname GW231102_232433_PYCBCLIVINGSTONSNR\endcsname{\reviewed{\text{--}}}
\expandafter\def\csname GW231104_133418_PYCBCLIVINGSTONSNR\endcsname{\reviewed{\ensuremath{8.7}}}
\expandafter\def\csname GW231108_125142_PYCBCLIVINGSTONSNR\endcsname{\reviewed{\ensuremath{9.3}}}
\expandafter\def\csname GW231110_040320_PYCBCLIVINGSTONSNR\endcsname{\reviewed{\ensuremath{8.9}}}
\expandafter\def\csname GW231113_062050_PYCBCLIVINGSTONSNR\endcsname{\reviewed{\ensuremath{5.1}}}
\expandafter\def\csname GW231113_112825_PYCBCLIVINGSTONSNR\endcsname{\reviewed{\text{--}}}
\expandafter\def\csname GW231113_122623_PYCBCLIVINGSTONSNR\endcsname{\reviewed{\ensuremath{6.5}}}
\expandafter\def\csname GW231113_150041_PYCBCLIVINGSTONSNR\endcsname{\reviewed{\ensuremath{4.6}}}
\expandafter\def\csname GW231113_200417_PYCBCLIVINGSTONSNR\endcsname{\reviewed{\ensuremath{6.5}}}
\expandafter\def\csname GW231114_043211_PYCBCLIVINGSTONSNR\endcsname{\reviewed{\ensuremath{6.0}}}
\expandafter\def\csname GW231118_005626_PYCBCLIVINGSTONSNR\endcsname{\reviewed{\ensuremath{7.4}}}
\expandafter\def\csname GW231118_071402_PYCBCLIVINGSTONSNR\endcsname{\reviewed{\ensuremath{6.1}}}
\expandafter\def\csname GW231118_090602_PYCBCLIVINGSTONSNR\endcsname{\reviewed{\ensuremath{7.6}}}
\expandafter\def\csname GW231119_075248_PYCBCLIVINGSTONSNR\endcsname{\reviewed{\ensuremath{6.5}}}
\expandafter\def\csname GW231120_022103_PYCBCLIVINGSTONSNR\endcsname{\reviewed{\ensuremath{7.6}}}
\expandafter\def\csname GW231123_135430_PYCBCLIVINGSTONSNR\endcsname{\reviewed{\ensuremath{15.8}}}
\expandafter\def\csname GW231126_010928_PYCBCLIVINGSTONSNR\endcsname{\reviewed{\ensuremath{5.6}}}
\expandafter\def\csname GW231127_061546_PYCBCLIVINGSTONSNR\endcsname{\reviewed{\ensuremath{4.9}}}
\expandafter\def\csname GW231127_165300_PYCBCLIVINGSTONSNR\endcsname{\reviewed{\ensuremath{5.4}}}
\expandafter\def\csname GW231129_081745_PYCBCLIVINGSTONSNR\endcsname{\reviewed{\ensuremath{5.2}}}
\expandafter\def\csname GW231204_090648_PYCBCLIVINGSTONSNR\endcsname{\reviewed{\text{--}}}
\expandafter\def\csname GW231206_010629_PYCBCLIVINGSTONSNR\endcsname{\reviewed{\ensuremath{5.6}}}
\expandafter\def\csname GW231206_233134_PYCBCLIVINGSTONSNR\endcsname{\reviewed{\ensuremath{9.2}}}
\expandafter\def\csname GW231206_233901_PYCBCLIVINGSTONSNR\endcsname{\reviewed{\ensuremath{17.5}}}
\expandafter\def\csname GW231213_111417_PYCBCLIVINGSTONSNR\endcsname{\reviewed{\ensuremath{7.9}}}
\expandafter\def\csname GW231220_173406_PYCBCLIVINGSTONSNR\endcsname{\reviewed{\ensuremath{5.3}}}
\expandafter\def\csname GW231221_135041_PYCBCLIVINGSTONSNR\endcsname{\reviewed{\ensuremath{4.4}}}
\expandafter\def\csname GW231223_032836_PYCBCLIVINGSTONSNR\endcsname{\reviewed{\ensuremath{6.2}}}
\expandafter\def\csname GW231223_075055_PYCBCLIVINGSTONSNR\endcsname{\reviewed{\ensuremath{6.1}}}
\expandafter\def\csname GW231223_202619_PYCBCLIVINGSTONSNR\endcsname{\reviewed{\text{--}}}
\expandafter\def\csname GW231224_024321_PYCBCLIVINGSTONSNR\endcsname{\reviewed{\ensuremath{10.3}}}
\expandafter\def\csname GW231226_101520_PYCBCLIVINGSTONSNR\endcsname{\reviewed{\ensuremath{20.3}}}
\expandafter\def\csname GW231230_170116_PYCBCLIVINGSTONSNR\endcsname{\reviewed{\text{--}}}
\expandafter\def\csname GW231231_120147_PYCBCLIVINGSTONSNR\endcsname{\reviewed{\ensuremath{5.9}}}
\expandafter\def\csname GW231231_154016_PYCBCLIVINGSTONSNR\endcsname{\reviewed{\text{--}}}
\expandafter\def\csname GW240104_164932_PYCBCLIVINGSTONSNR\endcsname{\reviewed{\text{--}}}
\expandafter\def\csname GW240105_151143_PYCBCLIVINGSTONSNR\endcsname{\reviewed{\text{--}}}
\expandafter\def\csname GW240107_013215_PYCBCLIVINGSTONSNR\endcsname{\reviewed{\ensuremath{5.3}}}
\expandafter\def\csname GW240109_050431_PYCBCLIVINGSTONSNR\endcsname{\reviewed{\text{--}}}

\expandafter\def\csname GW230517_044807_PYCBCHANFORDSNR\endcsname{\reviewed{\text{--}}}
\expandafter\def\csname GW230518_125908_PYCBCHANFORDSNR\endcsname{\reviewed{\ensuremath{10.2}}}
\expandafter\def\csname GW230528_145129_PYCBCHANFORDSNR\endcsname{\reviewed{\text{--}}}
\expandafter\def\csname GW230529_181500_PYCBCHANFORDSNR\endcsname{\reviewed{\text{--}}}
\expandafter\def\csname GW230531_141100_PYCBCHANFORDSNR\endcsname{\reviewed{\text{--}}}
\expandafter\def\csname GW230601_224134_PYCBCHANFORDSNR\endcsname{\reviewed{\ensuremath{8.7}}}
\expandafter\def\csname GW230603_174756_PYCBCHANFORDSNR\endcsname{\reviewed{\ensuremath{5.5}}}
\expandafter\def\csname GW230605_065343_PYCBCHANFORDSNR\endcsname{\reviewed{\ensuremath{7.2}}}
\expandafter\def\csname GW230606_004305_PYCBCHANFORDSNR\endcsname{\reviewed{\ensuremath{9.4}}}
\expandafter\def\csname GW230606_024545_PYCBCHANFORDSNR\endcsname{\reviewed{\ensuremath{5.2}}}
\expandafter\def\csname GW230606_065320_PYCBCHANFORDSNR\endcsname{\reviewed{\text{--}}}
\expandafter\def\csname GW230608_205047_PYCBCHANFORDSNR\endcsname{\reviewed{\text{--}}}
\expandafter\def\csname GW230609_010824_PYCBCHANFORDSNR\endcsname{\reviewed{\ensuremath{5.5}}}
\expandafter\def\csname GW230609_064958_PYCBCHANFORDSNR\endcsname{\reviewed{\ensuremath{5.7}}}
\expandafter\def\csname GW230610_061439_PYCBCHANFORDSNR\endcsname{\reviewed{\text{--}}}
\expandafter\def\csname GW230615_160825_PYCBCHANFORDSNR\endcsname{\reviewed{\text{--}}}
\expandafter\def\csname GW230618_102550_PYCBCHANFORDSNR\endcsname{\reviewed{\ensuremath{4.2}}}
\expandafter\def\csname GW230624_113103_PYCBCHANFORDSNR\endcsname{\reviewed{\ensuremath{8.1}}}
\expandafter\def\csname GW230624_214944_PYCBCHANFORDSNR\endcsname{\reviewed{\ensuremath{10.6}}}
\expandafter\def\csname GW230625_211655_PYCBCHANFORDSNR\endcsname{\reviewed{\ensuremath{5.6}}}
\expandafter\def\csname GW230627_015337_PYCBCHANFORDSNR\endcsname{\reviewed{\ensuremath{22.0}}}
\expandafter\def\csname GW230628_231200_PYCBCHANFORDSNR\endcsname{\reviewed{\ensuremath{12.8}}}
\expandafter\def\csname GW230630_070659_PYCBCHANFORDSNR\endcsname{\reviewed{\text{--}}}
\expandafter\def\csname GW230630_125806_PYCBCHANFORDSNR\endcsname{\reviewed{\ensuremath{5.2}}}
\expandafter\def\csname GW230630_234532_PYCBCHANFORDSNR\endcsname{\reviewed{\ensuremath{7.2}}}
\expandafter\def\csname GW230702_162025_PYCBCHANFORDSNR\endcsname{\reviewed{\text{--}}}
\expandafter\def\csname GW230702_185453_PYCBCHANFORDSNR\endcsname{\reviewed{\ensuremath{5.6}}}
\expandafter\def\csname GW230704_021211_PYCBCHANFORDSNR\endcsname{\reviewed{\ensuremath{5.1}}}
\expandafter\def\csname GW230704_212616_PYCBCHANFORDSNR\endcsname{\reviewed{\text{--}}}
\expandafter\def\csname GW230706_104333_PYCBCHANFORDSNR\endcsname{\reviewed{\ensuremath{5.9}}}
\expandafter\def\csname GW230707_124047_PYCBCHANFORDSNR\endcsname{\reviewed{\ensuremath{6.2}}}
\expandafter\def\csname GW230708_053705_PYCBCHANFORDSNR\endcsname{\reviewed{\ensuremath{7.1}}}
\expandafter\def\csname GW230708_071859_PYCBCHANFORDSNR\endcsname{\reviewed{\ensuremath{5.0}}}
\expandafter\def\csname GW230708_230935_PYCBCHANFORDSNR\endcsname{\reviewed{\ensuremath{7.4}}}
\expandafter\def\csname GW230709_063445_PYCBCHANFORDSNR\endcsname{\reviewed{\ensuremath{5.0}}}
\expandafter\def\csname GW230709_122727_PYCBCHANFORDSNR\endcsname{\reviewed{\ensuremath{6.8}}}
\expandafter\def\csname GW230712_090405_PYCBCHANFORDSNR\endcsname{\reviewed{\ensuremath{4.5}}}
\expandafter\def\csname GW230717_102139_PYCBCHANFORDSNR\endcsname{\reviewed{\ensuremath{4.9}}}
\expandafter\def\csname GW230721_222634_PYCBCHANFORDSNR\endcsname{\reviewed{\text{--}}}
\expandafter\def\csname GW230723_084820_PYCBCHANFORDSNR\endcsname{\reviewed{\text{--}}}
\expandafter\def\csname GW230723_101834_PYCBCHANFORDSNR\endcsname{\reviewed{\ensuremath{7.6}}}
\expandafter\def\csname GW230726_002940_PYCBCHANFORDSNR\endcsname{\reviewed{\text{--}}}
\expandafter\def\csname GW230728_083628_PYCBCHANFORDSNR\endcsname{\reviewed{\text{--}}}
\expandafter\def\csname GW230729_082317_PYCBCHANFORDSNR\endcsname{\reviewed{\ensuremath{7.0}}}
\expandafter\def\csname GW230731_215307_PYCBCHANFORDSNR\endcsname{\reviewed{\ensuremath{8.0}}}
\expandafter\def\csname GW230803_033412_PYCBCHANFORDSNR\endcsname{\reviewed{\ensuremath{6.1}}}
\expandafter\def\csname GW230805_034249_PYCBCHANFORDSNR\endcsname{\reviewed{\ensuremath{6.1}}}
\expandafter\def\csname GW230806_204041_PYCBCHANFORDSNR\endcsname{\reviewed{\ensuremath{6.9}}}
\expandafter\def\csname GW230807_205045_PYCBCHANFORDSNR\endcsname{\reviewed{\text{--}}}
\expandafter\def\csname GW230811_032116_PYCBCHANFORDSNR\endcsname{\reviewed{\ensuremath{6.4}}}
\expandafter\def\csname GW230814_061920_PYCBCHANFORDSNR\endcsname{\reviewed{\ensuremath{7.1}}}
\expandafter\def\csname GW230814_230901_PYCBCHANFORDSNR\endcsname{\reviewed{\text{--}}}
\expandafter\def\csname GW230817_212349_PYCBCHANFORDSNR\endcsname{\reviewed{\ensuremath{5.6}}}
\expandafter\def\csname GW230819_171910_PYCBCHANFORDSNR\endcsname{\reviewed{\ensuremath{6.9}}}
\expandafter\def\csname GW230820_212515_PYCBCHANFORDSNR\endcsname{\reviewed{\ensuremath{7.4}}}
\expandafter\def\csname GW230822_230337_PYCBCHANFORDSNR\endcsname{\reviewed{\ensuremath{4.2}}}
\expandafter\def\csname GW230823_142524_PYCBCHANFORDSNR\endcsname{\reviewed{\ensuremath{7.2}}}
\expandafter\def\csname GW230824_033047_PYCBCHANFORDSNR\endcsname{\reviewed{\ensuremath{6.6}}}
\expandafter\def\csname GW230824_135331_PYCBCHANFORDSNR\endcsname{\reviewed{\text{--}}}
\expandafter\def\csname GW230825_041334_PYCBCHANFORDSNR\endcsname{\reviewed{\ensuremath{6.9}}}
\expandafter\def\csname GW230830_064744_PYCBCHANFORDSNR\endcsname{\reviewed{\text{--}}}
\expandafter\def\csname GW230831_015414_PYCBCHANFORDSNR\endcsname{\reviewed{\ensuremath{6.5}}}
\expandafter\def\csname GW230831_134621_PYCBCHANFORDSNR\endcsname{\reviewed{\ensuremath{5.5}}}
\expandafter\def\csname GW230902_122814_PYCBCHANFORDSNR\endcsname{\reviewed{\text{--}}}
\expandafter\def\csname GW230902_150325_PYCBCHANFORDSNR\endcsname{\reviewed{\text{--}}}
\expandafter\def\csname GW230902_172430_PYCBCHANFORDSNR\endcsname{\reviewed{\ensuremath{6.0}}}
\expandafter\def\csname GW230902_224555_PYCBCHANFORDSNR\endcsname{\reviewed{\ensuremath{6.3}}}
\expandafter\def\csname GW230904_051013_PYCBCHANFORDSNR\endcsname{\reviewed{\ensuremath{6.2}}}
\expandafter\def\csname GW230904_152545_PYCBCHANFORDSNR\endcsname{\reviewed{\ensuremath{5.6}}}
\expandafter\def\csname GW230911_195324_PYCBCHANFORDSNR\endcsname{\reviewed{\ensuremath{11.1}}}
\expandafter\def\csname GW230914_111401_PYCBCHANFORDSNR\endcsname{\reviewed{\ensuremath{10.3}}}
\expandafter\def\csname GW230919_215712_PYCBCHANFORDSNR\endcsname{\reviewed{\ensuremath{11.5}}}
\expandafter\def\csname GW230920_064709_PYCBCHANFORDSNR\endcsname{\reviewed{\ensuremath{7.5}}}
\expandafter\def\csname GW230920_071124_PYCBCHANFORDSNR\endcsname{\reviewed{\ensuremath{6.9}}}
\expandafter\def\csname GW230922_020344_PYCBCHANFORDSNR\endcsname{\reviewed{\ensuremath{6.5}}}
\expandafter\def\csname GW230922_040658_PYCBCHANFORDSNR\endcsname{\reviewed{\ensuremath{8.1}}}
\expandafter\def\csname GW230924_124453_PYCBCHANFORDSNR\endcsname{\reviewed{\ensuremath{9.7}}}
\expandafter\def\csname GW230925_143957_PYCBCHANFORDSNR\endcsname{\reviewed{\text{--}}}
\expandafter\def\csname GW230927_043729_PYCBCHANFORDSNR\endcsname{\reviewed{\ensuremath{8.7}}}
\expandafter\def\csname GW230927_153832_PYCBCHANFORDSNR\endcsname{\reviewed{\ensuremath{11.6}}}
\expandafter\def\csname GW230928_215827_PYCBCHANFORDSNR\endcsname{\reviewed{\ensuremath{6.7}}}
\expandafter\def\csname GW230930_110730_PYCBCHANFORDSNR\endcsname{\reviewed{\ensuremath{6.1}}}
\expandafter\def\csname GW231001_140220_PYCBCHANFORDSNR\endcsname{\reviewed{\ensuremath{7.2}}}
\expandafter\def\csname GW231002_143916_PYCBCHANFORDSNR\endcsname{\reviewed{\ensuremath{5.2}}}
\expandafter\def\csname GW231004_232346_PYCBCHANFORDSNR\endcsname{\reviewed{\text{--}}}
\expandafter\def\csname GW231005_021030_PYCBCHANFORDSNR\endcsname{\reviewed{\ensuremath{6.6}}}
\expandafter\def\csname GW231005_091549_PYCBCHANFORDSNR\endcsname{\reviewed{\ensuremath{6.2}}}
\expandafter\def\csname GW231005_144455_PYCBCHANFORDSNR\endcsname{\reviewed{\ensuremath{5.2}}}
\expandafter\def\csname GW231007_134720_PYCBCHANFORDSNR\endcsname{\reviewed{\text{--}}}
\expandafter\def\csname GW231008_142521_PYCBCHANFORDSNR\endcsname{\reviewed{\ensuremath{6.1}}}
\expandafter\def\csname GW231013_135504_PYCBCHANFORDSNR\endcsname{\reviewed{\ensuremath{5.5}}}
\expandafter\def\csname GW231014_040532_PYCBCHANFORDSNR\endcsname{\reviewed{\ensuremath{6.2}}}
\expandafter\def\csname GW231018_233037_PYCBCHANFORDSNR\endcsname{\reviewed{\ensuremath{5.0}}}
\expandafter\def\csname GW231020_142947_PYCBCHANFORDSNR\endcsname{\reviewed{\ensuremath{9.9}}}
\expandafter\def\csname GW231024_023603_PYCBCHANFORDSNR\endcsname{\reviewed{\text{--}}}
\expandafter\def\csname GW231025_142306_PYCBCHANFORDSNR\endcsname{\reviewed{\text{--}}}
\expandafter\def\csname GW231026_130704_PYCBCHANFORDSNR\endcsname{\reviewed{\ensuremath{5.8}}}
\expandafter\def\csname GW231028_153006_PYCBCHANFORDSNR\endcsname{\reviewed{\ensuremath{11.8}}}
\expandafter\def\csname GW231029_111508_PYCBCHANFORDSNR\endcsname{\reviewed{\text{--}}}
\expandafter\def\csname GW231102_052214_PYCBCHANFORDSNR\endcsname{\reviewed{\text{--}}}
\expandafter\def\csname GW231102_071736_PYCBCHANFORDSNR\endcsname{\reviewed{\ensuremath{8.8}}}
\expandafter\def\csname GW231102_232433_PYCBCHANFORDSNR\endcsname{\reviewed{\text{--}}}
\expandafter\def\csname GW231104_133418_PYCBCHANFORDSNR\endcsname{\reviewed{\ensuremath{8.0}}}
\expandafter\def\csname GW231108_125142_PYCBCHANFORDSNR\endcsname{\reviewed{\ensuremath{8.0}}}
\expandafter\def\csname GW231110_040320_PYCBCHANFORDSNR\endcsname{\reviewed{\ensuremath{6.7}}}
\expandafter\def\csname GW231113_062050_PYCBCHANFORDSNR\endcsname{\reviewed{\ensuremath{5.8}}}
\expandafter\def\csname GW231113_112825_PYCBCHANFORDSNR\endcsname{\reviewed{\text{--}}}
\expandafter\def\csname GW231113_122623_PYCBCHANFORDSNR\endcsname{\reviewed{\ensuremath{5.6}}}
\expandafter\def\csname GW231113_150041_PYCBCHANFORDSNR\endcsname{\reviewed{\ensuremath{6.5}}}
\expandafter\def\csname GW231113_200417_PYCBCHANFORDSNR\endcsname{\reviewed{\ensuremath{8.3}}}
\expandafter\def\csname GW231114_043211_PYCBCHANFORDSNR\endcsname{\reviewed{\ensuremath{7.6}}}
\expandafter\def\csname GW231118_005626_PYCBCHANFORDSNR\endcsname{\reviewed{\ensuremath{7.4}}}
\expandafter\def\csname GW231118_071402_PYCBCHANFORDSNR\endcsname{\reviewed{\ensuremath{6.9}}}
\expandafter\def\csname GW231118_090602_PYCBCHANFORDSNR\endcsname{\reviewed{\ensuremath{7.7}}}
\expandafter\def\csname GW231119_075248_PYCBCHANFORDSNR\endcsname{\reviewed{\ensuremath{5.2}}}
\expandafter\def\csname GW231120_022103_PYCBCHANFORDSNR\endcsname{\reviewed{\ensuremath{5.9}}}
\expandafter\def\csname GW231123_135430_PYCBCHANFORDSNR\endcsname{\reviewed{\ensuremath{12.2}}}
\expandafter\def\csname GW231126_010928_PYCBCHANFORDSNR\endcsname{\reviewed{\ensuremath{6.6}}}
\expandafter\def\csname GW231127_061546_PYCBCHANFORDSNR\endcsname{\reviewed{\ensuremath{5.5}}}
\expandafter\def\csname GW231127_165300_PYCBCHANFORDSNR\endcsname{\reviewed{\ensuremath{7.9}}}
\expandafter\def\csname GW231129_081745_PYCBCHANFORDSNR\endcsname{\reviewed{\ensuremath{6.8}}}
\expandafter\def\csname GW231204_090648_PYCBCHANFORDSNR\endcsname{\reviewed{\text{--}}}
\expandafter\def\csname GW231206_010629_PYCBCHANFORDSNR\endcsname{\reviewed{\ensuremath{5.2}}}
\expandafter\def\csname GW231206_233134_PYCBCHANFORDSNR\endcsname{\reviewed{\ensuremath{6.9}}}
\expandafter\def\csname GW231206_233901_PYCBCHANFORDSNR\endcsname{\reviewed{\ensuremath{11.7}}}
\expandafter\def\csname GW231213_111417_PYCBCHANFORDSNR\endcsname{\reviewed{\ensuremath{6.3}}}
\expandafter\def\csname GW231220_173406_PYCBCHANFORDSNR\endcsname{\reviewed{\ensuremath{5.2}}}
\expandafter\def\csname GW231221_135041_PYCBCHANFORDSNR\endcsname{\reviewed{\ensuremath{7.1}}}
\expandafter\def\csname GW231223_032836_PYCBCHANFORDSNR\endcsname{\reviewed{\ensuremath{6.5}}}
\expandafter\def\csname GW231223_075055_PYCBCHANFORDSNR\endcsname{\reviewed{\ensuremath{7.2}}}
\expandafter\def\csname GW231223_202619_PYCBCHANFORDSNR\endcsname{\reviewed{\ensuremath{10.0}}}
\expandafter\def\csname GW231224_024321_PYCBCHANFORDSNR\endcsname{\reviewed{\ensuremath{8.4}}}
\expandafter\def\csname GW231226_101520_PYCBCHANFORDSNR\endcsname{\reviewed{\ensuremath{26.3}}}
\expandafter\def\csname GW231230_170116_PYCBCHANFORDSNR\endcsname{\reviewed{\text{--}}}
\expandafter\def\csname GW231231_120147_PYCBCHANFORDSNR\endcsname{\reviewed{\ensuremath{7.1}}}
\expandafter\def\csname GW231231_154016_PYCBCHANFORDSNR\endcsname{\reviewed{\ensuremath{13.4}}}
\expandafter\def\csname GW240104_164932_PYCBCHANFORDSNR\endcsname{\reviewed{\ensuremath{12.2}}}
\expandafter\def\csname GW240105_151143_PYCBCHANFORDSNR\endcsname{\reviewed{\ensuremath{25.9}}}
\expandafter\def\csname GW240107_013215_PYCBCHANFORDSNR\endcsname{\reviewed{\ensuremath{7.4}}}
\expandafter\def\csname GW240109_050431_PYCBCHANFORDSNR\endcsname{\reviewed{\ensuremath{10.0}}}

\expandafter\def\csname GW230517_044807_PYCBCVIRGOSNR\endcsname{\reviewed{\text{--}}}
\expandafter\def\csname GW230518_125908_PYCBCVIRGOSNR\endcsname{\reviewed{\text{--}}}
\expandafter\def\csname GW230528_145129_PYCBCVIRGOSNR\endcsname{\reviewed{\text{--}}}
\expandafter\def\csname GW230529_181500_PYCBCVIRGOSNR\endcsname{\reviewed{\text{--}}}
\expandafter\def\csname GW230531_141100_PYCBCVIRGOSNR\endcsname{\reviewed{\text{--}}}
\expandafter\def\csname GW230601_224134_PYCBCVIRGOSNR\endcsname{\reviewed{\text{--}}}
\expandafter\def\csname GW230603_174756_PYCBCVIRGOSNR\endcsname{\reviewed{\text{--}}}
\expandafter\def\csname GW230605_065343_PYCBCVIRGOSNR\endcsname{\reviewed{\text{--}}}
\expandafter\def\csname GW230606_004305_PYCBCVIRGOSNR\endcsname{\reviewed{\text{--}}}
\expandafter\def\csname GW230606_024545_PYCBCVIRGOSNR\endcsname{\reviewed{\text{--}}}
\expandafter\def\csname GW230606_065320_PYCBCVIRGOSNR\endcsname{\reviewed{\text{--}}}
\expandafter\def\csname GW230608_205047_PYCBCVIRGOSNR\endcsname{\reviewed{\text{--}}}
\expandafter\def\csname GW230609_010824_PYCBCVIRGOSNR\endcsname{\reviewed{\text{--}}}
\expandafter\def\csname GW230609_064958_PYCBCVIRGOSNR\endcsname{\reviewed{\text{--}}}
\expandafter\def\csname GW230610_061439_PYCBCVIRGOSNR\endcsname{\reviewed{\text{--}}}
\expandafter\def\csname GW230615_160825_PYCBCVIRGOSNR\endcsname{\reviewed{\text{--}}}
\expandafter\def\csname GW230618_102550_PYCBCVIRGOSNR\endcsname{\reviewed{\text{--}}}
\expandafter\def\csname GW230624_113103_PYCBCVIRGOSNR\endcsname{\reviewed{\text{--}}}
\expandafter\def\csname GW230624_214944_PYCBCVIRGOSNR\endcsname{\reviewed{\text{--}}}
\expandafter\def\csname GW230625_211655_PYCBCVIRGOSNR\endcsname{\reviewed{\text{--}}}
\expandafter\def\csname GW230627_015337_PYCBCVIRGOSNR\endcsname{\reviewed{\text{--}}}
\expandafter\def\csname GW230628_231200_PYCBCVIRGOSNR\endcsname{\reviewed{\text{--}}}
\expandafter\def\csname GW230630_070659_PYCBCVIRGOSNR\endcsname{\reviewed{\text{--}}}
\expandafter\def\csname GW230630_125806_PYCBCVIRGOSNR\endcsname{\reviewed{\text{--}}}
\expandafter\def\csname GW230630_234532_PYCBCVIRGOSNR\endcsname{\reviewed{\text{--}}}
\expandafter\def\csname GW230702_162025_PYCBCVIRGOSNR\endcsname{\reviewed{\text{--}}}
\expandafter\def\csname GW230702_185453_PYCBCVIRGOSNR\endcsname{\reviewed{\text{--}}}
\expandafter\def\csname GW230704_021211_PYCBCVIRGOSNR\endcsname{\reviewed{\text{--}}}
\expandafter\def\csname GW230704_212616_PYCBCVIRGOSNR\endcsname{\reviewed{\text{--}}}
\expandafter\def\csname GW230706_104333_PYCBCVIRGOSNR\endcsname{\reviewed{\text{--}}}
\expandafter\def\csname GW230707_124047_PYCBCVIRGOSNR\endcsname{\reviewed{\text{--}}}
\expandafter\def\csname GW230708_053705_PYCBCVIRGOSNR\endcsname{\reviewed{\text{--}}}
\expandafter\def\csname GW230708_071859_PYCBCVIRGOSNR\endcsname{\reviewed{\text{--}}}
\expandafter\def\csname GW230708_230935_PYCBCVIRGOSNR\endcsname{\reviewed{\text{--}}}
\expandafter\def\csname GW230709_063445_PYCBCVIRGOSNR\endcsname{\reviewed{\text{--}}}
\expandafter\def\csname GW230709_122727_PYCBCVIRGOSNR\endcsname{\reviewed{\text{--}}}
\expandafter\def\csname GW230712_090405_PYCBCVIRGOSNR\endcsname{\reviewed{\text{--}}}
\expandafter\def\csname GW230717_102139_PYCBCVIRGOSNR\endcsname{\reviewed{\text{--}}}
\expandafter\def\csname GW230721_222634_PYCBCVIRGOSNR\endcsname{\reviewed{\text{--}}}
\expandafter\def\csname GW230723_084820_PYCBCVIRGOSNR\endcsname{\reviewed{\text{--}}}
\expandafter\def\csname GW230723_101834_PYCBCVIRGOSNR\endcsname{\reviewed{\text{--}}}
\expandafter\def\csname GW230726_002940_PYCBCVIRGOSNR\endcsname{\reviewed{\text{--}}}
\expandafter\def\csname GW230728_083628_PYCBCVIRGOSNR\endcsname{\reviewed{\text{--}}}
\expandafter\def\csname GW230729_082317_PYCBCVIRGOSNR\endcsname{\reviewed{\text{--}}}
\expandafter\def\csname GW230731_215307_PYCBCVIRGOSNR\endcsname{\reviewed{\text{--}}}
\expandafter\def\csname GW230803_033412_PYCBCVIRGOSNR\endcsname{\reviewed{\text{--}}}
\expandafter\def\csname GW230805_034249_PYCBCVIRGOSNR\endcsname{\reviewed{\text{--}}}
\expandafter\def\csname GW230806_204041_PYCBCVIRGOSNR\endcsname{\reviewed{\text{--}}}
\expandafter\def\csname GW230807_205045_PYCBCVIRGOSNR\endcsname{\reviewed{\text{--}}}
\expandafter\def\csname GW230811_032116_PYCBCVIRGOSNR\endcsname{\reviewed{\text{--}}}
\expandafter\def\csname GW230814_061920_PYCBCVIRGOSNR\endcsname{\reviewed{\text{--}}}
\expandafter\def\csname GW230814_230901_PYCBCVIRGOSNR\endcsname{\reviewed{\text{--}}}
\expandafter\def\csname GW230817_212349_PYCBCVIRGOSNR\endcsname{\reviewed{\text{--}}}
\expandafter\def\csname GW230819_171910_PYCBCVIRGOSNR\endcsname{\reviewed{\text{--}}}
\expandafter\def\csname GW230820_212515_PYCBCVIRGOSNR\endcsname{\reviewed{\text{--}}}
\expandafter\def\csname GW230822_230337_PYCBCVIRGOSNR\endcsname{\reviewed{\text{--}}}
\expandafter\def\csname GW230823_142524_PYCBCVIRGOSNR\endcsname{\reviewed{\text{--}}}
\expandafter\def\csname GW230824_033047_PYCBCVIRGOSNR\endcsname{\reviewed{\text{--}}}
\expandafter\def\csname GW230824_135331_PYCBCVIRGOSNR\endcsname{\reviewed{\text{--}}}
\expandafter\def\csname GW230825_041334_PYCBCVIRGOSNR\endcsname{\reviewed{\text{--}}}
\expandafter\def\csname GW230830_064744_PYCBCVIRGOSNR\endcsname{\reviewed{\text{--}}}
\expandafter\def\csname GW230831_015414_PYCBCVIRGOSNR\endcsname{\reviewed{\text{--}}}
\expandafter\def\csname GW230831_134621_PYCBCVIRGOSNR\endcsname{\reviewed{\text{--}}}
\expandafter\def\csname GW230902_122814_PYCBCVIRGOSNR\endcsname{\reviewed{\text{--}}}
\expandafter\def\csname GW230902_150325_PYCBCVIRGOSNR\endcsname{\reviewed{\text{--}}}
\expandafter\def\csname GW230902_172430_PYCBCVIRGOSNR\endcsname{\reviewed{\text{--}}}
\expandafter\def\csname GW230902_224555_PYCBCVIRGOSNR\endcsname{\reviewed{\text{--}}}
\expandafter\def\csname GW230904_051013_PYCBCVIRGOSNR\endcsname{\reviewed{\text{--}}}
\expandafter\def\csname GW230904_152545_PYCBCVIRGOSNR\endcsname{\reviewed{\text{--}}}
\expandafter\def\csname GW230911_195324_PYCBCVIRGOSNR\endcsname{\reviewed{\text{--}}}
\expandafter\def\csname GW230914_111401_PYCBCVIRGOSNR\endcsname{\reviewed{\text{--}}}
\expandafter\def\csname GW230919_215712_PYCBCVIRGOSNR\endcsname{\reviewed{\text{--}}}
\expandafter\def\csname GW230920_064709_PYCBCVIRGOSNR\endcsname{\reviewed{\text{--}}}
\expandafter\def\csname GW230920_071124_PYCBCVIRGOSNR\endcsname{\reviewed{\text{--}}}
\expandafter\def\csname GW230922_020344_PYCBCVIRGOSNR\endcsname{\reviewed{\text{--}}}
\expandafter\def\csname GW230922_040658_PYCBCVIRGOSNR\endcsname{\reviewed{\text{--}}}
\expandafter\def\csname GW230924_124453_PYCBCVIRGOSNR\endcsname{\reviewed{\text{--}}}
\expandafter\def\csname GW230925_143957_PYCBCVIRGOSNR\endcsname{\reviewed{\text{--}}}
\expandafter\def\csname GW230927_043729_PYCBCVIRGOSNR\endcsname{\reviewed{\text{--}}}
\expandafter\def\csname GW230927_153832_PYCBCVIRGOSNR\endcsname{\reviewed{\text{--}}}
\expandafter\def\csname GW230928_215827_PYCBCVIRGOSNR\endcsname{\reviewed{\text{--}}}
\expandafter\def\csname GW230930_110730_PYCBCVIRGOSNR\endcsname{\reviewed{\text{--}}}
\expandafter\def\csname GW231001_140220_PYCBCVIRGOSNR\endcsname{\reviewed{\text{--}}}
\expandafter\def\csname GW231002_143916_PYCBCVIRGOSNR\endcsname{\reviewed{\text{--}}}
\expandafter\def\csname GW231004_232346_PYCBCVIRGOSNR\endcsname{\reviewed{\text{--}}}
\expandafter\def\csname GW231005_021030_PYCBCVIRGOSNR\endcsname{\reviewed{\text{--}}}
\expandafter\def\csname GW231005_091549_PYCBCVIRGOSNR\endcsname{\reviewed{\text{--}}}
\expandafter\def\csname GW231005_144455_PYCBCVIRGOSNR\endcsname{\reviewed{\text{--}}}
\expandafter\def\csname GW231007_134720_PYCBCVIRGOSNR\endcsname{\reviewed{\text{--}}}
\expandafter\def\csname GW231008_142521_PYCBCVIRGOSNR\endcsname{\reviewed{\text{--}}}
\expandafter\def\csname GW231013_135504_PYCBCVIRGOSNR\endcsname{\reviewed{\text{--}}}
\expandafter\def\csname GW231014_040532_PYCBCVIRGOSNR\endcsname{\reviewed{\text{--}}}
\expandafter\def\csname GW231018_233037_PYCBCVIRGOSNR\endcsname{\reviewed{\text{--}}}
\expandafter\def\csname GW231020_142947_PYCBCVIRGOSNR\endcsname{\reviewed{\text{--}}}
\expandafter\def\csname GW231024_023603_PYCBCVIRGOSNR\endcsname{\reviewed{\text{--}}}
\expandafter\def\csname GW231025_142306_PYCBCVIRGOSNR\endcsname{\reviewed{\text{--}}}
\expandafter\def\csname GW231026_130704_PYCBCVIRGOSNR\endcsname{\reviewed{\text{--}}}
\expandafter\def\csname GW231028_153006_PYCBCVIRGOSNR\endcsname{\reviewed{\text{--}}}
\expandafter\def\csname GW231029_111508_PYCBCVIRGOSNR\endcsname{\reviewed{\text{--}}}
\expandafter\def\csname GW231102_052214_PYCBCVIRGOSNR\endcsname{\reviewed{\text{--}}}
\expandafter\def\csname GW231102_071736_PYCBCVIRGOSNR\endcsname{\reviewed{\text{--}}}
\expandafter\def\csname GW231102_232433_PYCBCVIRGOSNR\endcsname{\reviewed{\text{--}}}
\expandafter\def\csname GW231104_133418_PYCBCVIRGOSNR\endcsname{\reviewed{\text{--}}}
\expandafter\def\csname GW231108_125142_PYCBCVIRGOSNR\endcsname{\reviewed{\text{--}}}
\expandafter\def\csname GW231110_040320_PYCBCVIRGOSNR\endcsname{\reviewed{\text{--}}}
\expandafter\def\csname GW231113_062050_PYCBCVIRGOSNR\endcsname{\reviewed{\text{--}}}
\expandafter\def\csname GW231113_112825_PYCBCVIRGOSNR\endcsname{\reviewed{\text{--}}}
\expandafter\def\csname GW231113_122623_PYCBCVIRGOSNR\endcsname{\reviewed{\text{--}}}
\expandafter\def\csname GW231113_150041_PYCBCVIRGOSNR\endcsname{\reviewed{\text{--}}}
\expandafter\def\csname GW231113_200417_PYCBCVIRGOSNR\endcsname{\reviewed{\text{--}}}
\expandafter\def\csname GW231114_043211_PYCBCVIRGOSNR\endcsname{\reviewed{\text{--}}}
\expandafter\def\csname GW231118_005626_PYCBCVIRGOSNR\endcsname{\reviewed{\text{--}}}
\expandafter\def\csname GW231118_071402_PYCBCVIRGOSNR\endcsname{\reviewed{\text{--}}}
\expandafter\def\csname GW231118_090602_PYCBCVIRGOSNR\endcsname{\reviewed{\text{--}}}
\expandafter\def\csname GW231119_075248_PYCBCVIRGOSNR\endcsname{\reviewed{\text{--}}}
\expandafter\def\csname GW231120_022103_PYCBCVIRGOSNR\endcsname{\reviewed{\text{--}}}
\expandafter\def\csname GW231123_135430_PYCBCVIRGOSNR\endcsname{\reviewed{\text{--}}}
\expandafter\def\csname GW231126_010928_PYCBCVIRGOSNR\endcsname{\reviewed{\text{--}}}
\expandafter\def\csname GW231127_061546_PYCBCVIRGOSNR\endcsname{\reviewed{\text{--}}}
\expandafter\def\csname GW231127_165300_PYCBCVIRGOSNR\endcsname{\reviewed{\text{--}}}
\expandafter\def\csname GW231129_081745_PYCBCVIRGOSNR\endcsname{\reviewed{\text{--}}}
\expandafter\def\csname GW231204_090648_PYCBCVIRGOSNR\endcsname{\reviewed{\text{--}}}
\expandafter\def\csname GW231206_010629_PYCBCVIRGOSNR\endcsname{\reviewed{\text{--}}}
\expandafter\def\csname GW231206_233134_PYCBCVIRGOSNR\endcsname{\reviewed{\text{--}}}
\expandafter\def\csname GW231206_233901_PYCBCVIRGOSNR\endcsname{\reviewed{\text{--}}}
\expandafter\def\csname GW231213_111417_PYCBCVIRGOSNR\endcsname{\reviewed{\text{--}}}
\expandafter\def\csname GW231220_173406_PYCBCVIRGOSNR\endcsname{\reviewed{\text{--}}}
\expandafter\def\csname GW231221_135041_PYCBCVIRGOSNR\endcsname{\reviewed{\text{--}}}
\expandafter\def\csname GW231223_032836_PYCBCVIRGOSNR\endcsname{\reviewed{\text{--}}}
\expandafter\def\csname GW231223_075055_PYCBCVIRGOSNR\endcsname{\reviewed{\text{--}}}
\expandafter\def\csname GW231223_202619_PYCBCVIRGOSNR\endcsname{\reviewed{\text{--}}}
\expandafter\def\csname GW231224_024321_PYCBCVIRGOSNR\endcsname{\reviewed{\text{--}}}
\expandafter\def\csname GW231226_101520_PYCBCVIRGOSNR\endcsname{\reviewed{\text{--}}}
\expandafter\def\csname GW231230_170116_PYCBCVIRGOSNR\endcsname{\reviewed{\text{--}}}
\expandafter\def\csname GW231231_120147_PYCBCVIRGOSNR\endcsname{\reviewed{\text{--}}}
\expandafter\def\csname GW231231_154016_PYCBCVIRGOSNR\endcsname{\reviewed{\text{--}}}
\expandafter\def\csname GW240104_164932_PYCBCVIRGOSNR\endcsname{\reviewed{\text{--}}}
\expandafter\def\csname GW240105_151143_PYCBCVIRGOSNR\endcsname{\reviewed{\text{--}}}
\expandafter\def\csname GW240107_013215_PYCBCVIRGOSNR\endcsname{\reviewed{\text{--}}}
\expandafter\def\csname GW240109_050431_PYCBCVIRGOSNR\endcsname{\reviewed{\text{--}}}

\expandafter\def\csname GW230517_044807_PYCBCMEETSFARTHRESH\endcsname{\reviewed{}}
\expandafter\def\csname GW230518_125908_PYCBCMEETSFARTHRESH\endcsname{\reviewed{}}
\expandafter\def\csname GW230528_145129_PYCBCMEETSFARTHRESH\endcsname{\reviewed{}}
\expandafter\def\csname GW230529_181500_PYCBCMEETSFARTHRESH\endcsname{\reviewed{}}
\expandafter\def\csname GW230531_141100_PYCBCMEETSFARTHRESH\endcsname{\reviewed{\it }}
\expandafter\def\csname GW230601_224134_PYCBCMEETSFARTHRESH\endcsname{\reviewed{}}
\expandafter\def\csname GW230603_174756_PYCBCMEETSFARTHRESH\endcsname{\reviewed{\it }}
\expandafter\def\csname GW230605_065343_PYCBCMEETSFARTHRESH\endcsname{\reviewed{}}
\expandafter\def\csname GW230606_004305_PYCBCMEETSFARTHRESH\endcsname{\reviewed{}}
\expandafter\def\csname GW230606_024545_PYCBCMEETSFARTHRESH\endcsname{\reviewed{\it }}
\expandafter\def\csname GW230606_065320_PYCBCMEETSFARTHRESH\endcsname{\reviewed{}}
\expandafter\def\csname GW230608_205047_PYCBCMEETSFARTHRESH\endcsname{\reviewed{}}
\expandafter\def\csname GW230609_010824_PYCBCMEETSFARTHRESH\endcsname{\reviewed{\it }}
\expandafter\def\csname GW230609_064958_PYCBCMEETSFARTHRESH\endcsname{\reviewed{}}
\expandafter\def\csname GW230610_061439_PYCBCMEETSFARTHRESH\endcsname{\reviewed{}}
\expandafter\def\csname GW230615_160825_PYCBCMEETSFARTHRESH\endcsname{\reviewed{}}
\expandafter\def\csname GW230618_102550_PYCBCMEETSFARTHRESH\endcsname{\reviewed{\it }}
\expandafter\def\csname GW230624_113103_PYCBCMEETSFARTHRESH\endcsname{\reviewed{}}
\expandafter\def\csname GW230624_214944_PYCBCMEETSFARTHRESH\endcsname{\reviewed{\it }}
\expandafter\def\csname GW230625_211655_PYCBCMEETSFARTHRESH\endcsname{\reviewed{\it }}
\expandafter\def\csname GW230627_015337_PYCBCMEETSFARTHRESH\endcsname{\reviewed{}}
\expandafter\def\csname GW230628_231200_PYCBCMEETSFARTHRESH\endcsname{\reviewed{}}
\expandafter\def\csname GW230630_070659_PYCBCMEETSFARTHRESH\endcsname{\reviewed{}}
\expandafter\def\csname GW230630_125806_PYCBCMEETSFARTHRESH\endcsname{\reviewed{}}
\expandafter\def\csname GW230630_234532_PYCBCMEETSFARTHRESH\endcsname{\reviewed{}}
\expandafter\def\csname GW230702_162025_PYCBCMEETSFARTHRESH\endcsname{\reviewed{}}
\expandafter\def\csname GW230702_185453_PYCBCMEETSFARTHRESH\endcsname{\reviewed{}}
\expandafter\def\csname GW230704_021211_PYCBCMEETSFARTHRESH\endcsname{\reviewed{}}
\expandafter\def\csname GW230704_212616_PYCBCMEETSFARTHRESH\endcsname{\reviewed{}}
\expandafter\def\csname GW230706_104333_PYCBCMEETSFARTHRESH\endcsname{\reviewed{}}
\expandafter\def\csname GW230707_124047_PYCBCMEETSFARTHRESH\endcsname{\reviewed{}}
\expandafter\def\csname GW230708_053705_PYCBCMEETSFARTHRESH\endcsname{\reviewed{}}
\expandafter\def\csname GW230708_071859_PYCBCMEETSFARTHRESH\endcsname{\reviewed{\it }}
\expandafter\def\csname GW230708_230935_PYCBCMEETSFARTHRESH\endcsname{\reviewed{}}
\expandafter\def\csname GW230709_063445_PYCBCMEETSFARTHRESH\endcsname{\reviewed{\it }}
\expandafter\def\csname GW230709_122727_PYCBCMEETSFARTHRESH\endcsname{\reviewed{}}
\expandafter\def\csname GW230712_090405_PYCBCMEETSFARTHRESH\endcsname{\reviewed{\it }}
\expandafter\def\csname GW230717_102139_PYCBCMEETSFARTHRESH\endcsname{\reviewed{\it }}
\expandafter\def\csname GW230721_222634_PYCBCMEETSFARTHRESH\endcsname{\reviewed{}}
\expandafter\def\csname GW230723_084820_PYCBCMEETSFARTHRESH\endcsname{\reviewed{}}
\expandafter\def\csname GW230723_101834_PYCBCMEETSFARTHRESH\endcsname{\reviewed{}}
\expandafter\def\csname GW230726_002940_PYCBCMEETSFARTHRESH\endcsname{\reviewed{\it }}
\expandafter\def\csname GW230728_083628_PYCBCMEETSFARTHRESH\endcsname{\reviewed{}}
\expandafter\def\csname GW230729_082317_PYCBCMEETSFARTHRESH\endcsname{\reviewed{\it }}
\expandafter\def\csname GW230731_215307_PYCBCMEETSFARTHRESH\endcsname{\reviewed{}}
\expandafter\def\csname GW230803_033412_PYCBCMEETSFARTHRESH\endcsname{\reviewed{}}
\expandafter\def\csname GW230805_034249_PYCBCMEETSFARTHRESH\endcsname{\reviewed{}}
\expandafter\def\csname GW230806_204041_PYCBCMEETSFARTHRESH\endcsname{\reviewed{}}
\expandafter\def\csname GW230807_205045_PYCBCMEETSFARTHRESH\endcsname{\reviewed{}}
\expandafter\def\csname GW230811_032116_PYCBCMEETSFARTHRESH\endcsname{\reviewed{}}
\expandafter\def\csname GW230814_061920_PYCBCMEETSFARTHRESH\endcsname{\reviewed{}}
\expandafter\def\csname GW230814_230901_PYCBCMEETSFARTHRESH\endcsname{\reviewed{}}
\expandafter\def\csname GW230817_212349_PYCBCMEETSFARTHRESH\endcsname{\reviewed{\it }}
\expandafter\def\csname GW230819_171910_PYCBCMEETSFARTHRESH\endcsname{\reviewed{\it }}
\expandafter\def\csname GW230820_212515_PYCBCMEETSFARTHRESH\endcsname{\reviewed{}}
\expandafter\def\csname GW230822_230337_PYCBCMEETSFARTHRESH\endcsname{\reviewed{\it }}
\expandafter\def\csname GW230823_142524_PYCBCMEETSFARTHRESH\endcsname{\reviewed{\it }}
\expandafter\def\csname GW230824_033047_PYCBCMEETSFARTHRESH\endcsname{\reviewed{}}
\expandafter\def\csname GW230824_135331_PYCBCMEETSFARTHRESH\endcsname{\reviewed{}}
\expandafter\def\csname GW230825_041334_PYCBCMEETSFARTHRESH\endcsname{\reviewed{}}
\expandafter\def\csname GW230830_064744_PYCBCMEETSFARTHRESH\endcsname{\reviewed{}}
\expandafter\def\csname GW230831_015414_PYCBCMEETSFARTHRESH\endcsname{\reviewed{}}
\expandafter\def\csname GW230831_134621_PYCBCMEETSFARTHRESH\endcsname{\reviewed{\it }}
\expandafter\def\csname GW230902_122814_PYCBCMEETSFARTHRESH\endcsname{\reviewed{}}
\expandafter\def\csname GW230902_150325_PYCBCMEETSFARTHRESH\endcsname{\reviewed{}}
\expandafter\def\csname GW230902_172430_PYCBCMEETSFARTHRESH\endcsname{\reviewed{\it }}
\expandafter\def\csname GW230902_224555_PYCBCMEETSFARTHRESH\endcsname{\reviewed{\it }}
\expandafter\def\csname GW230904_051013_PYCBCMEETSFARTHRESH\endcsname{\reviewed{}}
\expandafter\def\csname GW230904_152545_PYCBCMEETSFARTHRESH\endcsname{\reviewed{\it }}
\expandafter\def\csname GW230911_195324_PYCBCMEETSFARTHRESH\endcsname{\reviewed{}}
\expandafter\def\csname GW230914_111401_PYCBCMEETSFARTHRESH\endcsname{\reviewed{}}
\expandafter\def\csname GW230919_215712_PYCBCMEETSFARTHRESH\endcsname{\reviewed{}}
\expandafter\def\csname GW230920_064709_PYCBCMEETSFARTHRESH\endcsname{\reviewed{\it }}
\expandafter\def\csname GW230920_071124_PYCBCMEETSFARTHRESH\endcsname{\reviewed{}}
\expandafter\def\csname GW230922_020344_PYCBCMEETSFARTHRESH\endcsname{\reviewed{}}
\expandafter\def\csname GW230922_040658_PYCBCMEETSFARTHRESH\endcsname{\reviewed{}}
\expandafter\def\csname GW230924_124453_PYCBCMEETSFARTHRESH\endcsname{\reviewed{}}
\expandafter\def\csname GW230925_143957_PYCBCMEETSFARTHRESH\endcsname{\reviewed{}}
\expandafter\def\csname GW230927_043729_PYCBCMEETSFARTHRESH\endcsname{\reviewed{}}
\expandafter\def\csname GW230927_153832_PYCBCMEETSFARTHRESH\endcsname{\reviewed{}}
\expandafter\def\csname GW230928_215827_PYCBCMEETSFARTHRESH\endcsname{\reviewed{}}
\expandafter\def\csname GW230930_110730_PYCBCMEETSFARTHRESH\endcsname{\reviewed{}}
\expandafter\def\csname GW231001_140220_PYCBCMEETSFARTHRESH\endcsname{\reviewed{}}
\expandafter\def\csname GW231002_143916_PYCBCMEETSFARTHRESH\endcsname{\reviewed{\it }}
\expandafter\def\csname GW231004_232346_PYCBCMEETSFARTHRESH\endcsname{\reviewed{}}
\expandafter\def\csname GW231005_021030_PYCBCMEETSFARTHRESH\endcsname{\reviewed{}}
\expandafter\def\csname GW231005_091549_PYCBCMEETSFARTHRESH\endcsname{\reviewed{}}
\expandafter\def\csname GW231005_144455_PYCBCMEETSFARTHRESH\endcsname{\reviewed{\it }}
\expandafter\def\csname GW231007_134720_PYCBCMEETSFARTHRESH\endcsname{\reviewed{}}
\expandafter\def\csname GW231008_142521_PYCBCMEETSFARTHRESH\endcsname{\reviewed{}}
\expandafter\def\csname GW231013_135504_PYCBCMEETSFARTHRESH\endcsname{\reviewed{\it }}
\expandafter\def\csname GW231014_040532_PYCBCMEETSFARTHRESH\endcsname{\reviewed{}}
\expandafter\def\csname GW231018_233037_PYCBCMEETSFARTHRESH\endcsname{\reviewed{\it }}
\expandafter\def\csname GW231020_142947_PYCBCMEETSFARTHRESH\endcsname{\reviewed{}}
\expandafter\def\csname GW231024_023603_PYCBCMEETSFARTHRESH\endcsname{\reviewed{}}
\expandafter\def\csname GW231025_142306_PYCBCMEETSFARTHRESH\endcsname{\reviewed{}}
\expandafter\def\csname GW231026_130704_PYCBCMEETSFARTHRESH\endcsname{\reviewed{}}
\expandafter\def\csname GW231028_153006_PYCBCMEETSFARTHRESH\endcsname{\reviewed{}}
\expandafter\def\csname GW231029_111508_PYCBCMEETSFARTHRESH\endcsname{\reviewed{}}
\expandafter\def\csname GW231102_052214_PYCBCMEETSFARTHRESH\endcsname{\reviewed{}}
\expandafter\def\csname GW231102_071736_PYCBCMEETSFARTHRESH\endcsname{\reviewed{}}
\expandafter\def\csname GW231102_232433_PYCBCMEETSFARTHRESH\endcsname{\reviewed{}}
\expandafter\def\csname GW231104_133418_PYCBCMEETSFARTHRESH\endcsname{\reviewed{}}
\expandafter\def\csname GW231108_125142_PYCBCMEETSFARTHRESH\endcsname{\reviewed{}}
\expandafter\def\csname GW231110_040320_PYCBCMEETSFARTHRESH\endcsname{\reviewed{}}
\expandafter\def\csname GW231113_062050_PYCBCMEETSFARTHRESH\endcsname{\reviewed{\it }}
\expandafter\def\csname GW231113_112825_PYCBCMEETSFARTHRESH\endcsname{\reviewed{}}
\expandafter\def\csname GW231113_122623_PYCBCMEETSFARTHRESH\endcsname{\reviewed{}}
\expandafter\def\csname GW231113_150041_PYCBCMEETSFARTHRESH\endcsname{\reviewed{}}
\expandafter\def\csname GW231113_200417_PYCBCMEETSFARTHRESH\endcsname{\reviewed{}}
\expandafter\def\csname GW231114_043211_PYCBCMEETSFARTHRESH\endcsname{\reviewed{}}
\expandafter\def\csname GW231118_005626_PYCBCMEETSFARTHRESH\endcsname{\reviewed{}}
\expandafter\def\csname GW231118_071402_PYCBCMEETSFARTHRESH\endcsname{\reviewed{}}
\expandafter\def\csname GW231118_090602_PYCBCMEETSFARTHRESH\endcsname{\reviewed{}}
\expandafter\def\csname GW231119_075248_PYCBCMEETSFARTHRESH\endcsname{\reviewed{}}
\expandafter\def\csname GW231120_022103_PYCBCMEETSFARTHRESH\endcsname{\reviewed{\it }}
\expandafter\def\csname GW231123_135430_PYCBCMEETSFARTHRESH\endcsname{\reviewed{}}
\expandafter\def\csname GW231126_010928_PYCBCMEETSFARTHRESH\endcsname{\reviewed{\it }}
\expandafter\def\csname GW231127_061546_PYCBCMEETSFARTHRESH\endcsname{\reviewed{\it }}
\expandafter\def\csname GW231127_165300_PYCBCMEETSFARTHRESH\endcsname{\reviewed{}}
\expandafter\def\csname GW231129_081745_PYCBCMEETSFARTHRESH\endcsname{\reviewed{}}
\expandafter\def\csname GW231204_090648_PYCBCMEETSFARTHRESH\endcsname{\reviewed{}}
\expandafter\def\csname GW231206_010629_PYCBCMEETSFARTHRESH\endcsname{\reviewed{\it }}
\expandafter\def\csname GW231206_233134_PYCBCMEETSFARTHRESH\endcsname{\reviewed{}}
\expandafter\def\csname GW231206_233901_PYCBCMEETSFARTHRESH\endcsname{\reviewed{}}
\expandafter\def\csname GW231213_111417_PYCBCMEETSFARTHRESH\endcsname{\reviewed{}}
\expandafter\def\csname GW231220_173406_PYCBCMEETSFARTHRESH\endcsname{\reviewed{\it }}
\expandafter\def\csname GW231221_135041_PYCBCMEETSFARTHRESH\endcsname{\reviewed{\it }}
\expandafter\def\csname GW231223_032836_PYCBCMEETSFARTHRESH\endcsname{\reviewed{}}
\expandafter\def\csname GW231223_075055_PYCBCMEETSFARTHRESH\endcsname{\reviewed{}}
\expandafter\def\csname GW231223_202619_PYCBCMEETSFARTHRESH\endcsname{\reviewed{}}
\expandafter\def\csname GW231224_024321_PYCBCMEETSFARTHRESH\endcsname{\reviewed{}}
\expandafter\def\csname GW231226_101520_PYCBCMEETSFARTHRESH\endcsname{\reviewed{}}
\expandafter\def\csname GW231230_170116_PYCBCMEETSFARTHRESH\endcsname{\reviewed{}}
\expandafter\def\csname GW231231_120147_PYCBCMEETSFARTHRESH\endcsname{\reviewed{\it }}
\expandafter\def\csname GW231231_154016_PYCBCMEETSFARTHRESH\endcsname{\reviewed{}}
\expandafter\def\csname GW240104_164932_PYCBCMEETSFARTHRESH\endcsname{\reviewed{}}
\expandafter\def\csname GW240105_151143_PYCBCMEETSFARTHRESH\endcsname{\reviewed{\it }}
\expandafter\def\csname GW240107_013215_PYCBCMEETSFARTHRESH\endcsname{\reviewed{}}
\expandafter\def\csname GW240109_050431_PYCBCMEETSFARTHRESH\endcsname{\reviewed{}}

\expandafter\def\csname GW230517_044807_MEETSFARTHRESHOLDVETOED\endcsname{\reviewed{}}
\expandafter\def\csname GW230518_125908_MEETSFARTHRESHOLDVETOED\endcsname{\reviewed{}}
\expandafter\def\csname GW230528_145129_MEETSFARTHRESHOLDVETOED\endcsname{\reviewed{}}
\expandafter\def\csname GW230529_181500_MEETSFARTHRESHOLDVETOED\endcsname{\reviewed{}}
\expandafter\def\csname GW230531_141100_MEETSFARTHRESHOLDVETOED\endcsname{\reviewed{}}
\expandafter\def\csname GW230601_224134_MEETSFARTHRESHOLDVETOED\endcsname{\reviewed{}}
\expandafter\def\csname GW230603_174756_MEETSFARTHRESHOLDVETOED\endcsname{\reviewed{}}
\expandafter\def\csname GW230605_065343_MEETSFARTHRESHOLDVETOED\endcsname{\reviewed{}}
\expandafter\def\csname GW230606_004305_MEETSFARTHRESHOLDVETOED\endcsname{\reviewed{}}
\expandafter\def\csname GW230606_024545_MEETSFARTHRESHOLDVETOED\endcsname{\reviewed{}}
\expandafter\def\csname GW230606_065320_MEETSFARTHRESHOLDVETOED\endcsname{\reviewed{}}
\expandafter\def\csname GW230608_205047_MEETSFARTHRESHOLDVETOED\endcsname{\reviewed{}}
\expandafter\def\csname GW230609_010824_MEETSFARTHRESHOLDVETOED\endcsname{\reviewed{}}
\expandafter\def\csname GW230609_064958_MEETSFARTHRESHOLDVETOED\endcsname{\reviewed{}}
\expandafter\def\csname GW230610_061439_MEETSFARTHRESHOLDVETOED\endcsname{\reviewed{}}
\expandafter\def\csname GW230615_160825_MEETSFARTHRESHOLDVETOED\endcsname{\reviewed{}}
\expandafter\def\csname GW230618_102550_MEETSFARTHRESHOLDVETOED\endcsname{\reviewed{}}
\expandafter\def\csname GW230624_113103_MEETSFARTHRESHOLDVETOED\endcsname{\reviewed{}}
\expandafter\def\csname GW230624_214944_MEETSFARTHRESHOLDVETOED\endcsname{\reviewed{}}
\expandafter\def\csname GW230625_211655_MEETSFARTHRESHOLDVETOED\endcsname{\reviewed{}}
\expandafter\def\csname GW230627_015337_MEETSFARTHRESHOLDVETOED\endcsname{\reviewed{}}
\expandafter\def\csname GW230628_231200_MEETSFARTHRESHOLDVETOED\endcsname{\reviewed{}}
\expandafter\def\csname GW230630_070659_MEETSFARTHRESHOLDVETOED\endcsname{\reviewed{$^*$}}
\expandafter\def\csname GW230630_125806_MEETSFARTHRESHOLDVETOED\endcsname{\reviewed{}}
\expandafter\def\csname GW230630_234532_MEETSFARTHRESHOLDVETOED\endcsname{\reviewed{}}
\expandafter\def\csname GW230702_162025_MEETSFARTHRESHOLDVETOED\endcsname{\reviewed{}}
\expandafter\def\csname GW230702_185453_MEETSFARTHRESHOLDVETOED\endcsname{\reviewed{}}
\expandafter\def\csname GW230704_021211_MEETSFARTHRESHOLDVETOED\endcsname{\reviewed{}}
\expandafter\def\csname GW230704_212616_MEETSFARTHRESHOLDVETOED\endcsname{\reviewed{}}
\expandafter\def\csname GW230706_104333_MEETSFARTHRESHOLDVETOED\endcsname{\reviewed{}}
\expandafter\def\csname GW230707_124047_MEETSFARTHRESHOLDVETOED\endcsname{\reviewed{}}
\expandafter\def\csname GW230708_053705_MEETSFARTHRESHOLDVETOED\endcsname{\reviewed{}}
\expandafter\def\csname GW230708_071859_MEETSFARTHRESHOLDVETOED\endcsname{\reviewed{}}
\expandafter\def\csname GW230708_230935_MEETSFARTHRESHOLDVETOED\endcsname{\reviewed{}}
\expandafter\def\csname GW230709_063445_MEETSFARTHRESHOLDVETOED\endcsname{\reviewed{}}
\expandafter\def\csname GW230709_122727_MEETSFARTHRESHOLDVETOED\endcsname{\reviewed{}}
\expandafter\def\csname GW230712_090405_MEETSFARTHRESHOLDVETOED\endcsname{\reviewed{}}
\expandafter\def\csname GW230717_102139_MEETSFARTHRESHOLDVETOED\endcsname{\reviewed{}}
\expandafter\def\csname GW230721_222634_MEETSFARTHRESHOLDVETOED\endcsname{\reviewed{}}
\expandafter\def\csname GW230723_084820_MEETSFARTHRESHOLDVETOED\endcsname{\reviewed{}}
\expandafter\def\csname GW230723_101834_MEETSFARTHRESHOLDVETOED\endcsname{\reviewed{}}
\expandafter\def\csname GW230726_002940_MEETSFARTHRESHOLDVETOED\endcsname{\reviewed{}}
\expandafter\def\csname GW230728_083628_MEETSFARTHRESHOLDVETOED\endcsname{\reviewed{}}
\expandafter\def\csname GW230729_082317_MEETSFARTHRESHOLDVETOED\endcsname{\reviewed{}}
\expandafter\def\csname GW230731_215307_MEETSFARTHRESHOLDVETOED\endcsname{\reviewed{}}
\expandafter\def\csname GW230803_033412_MEETSFARTHRESHOLDVETOED\endcsname{\reviewed{}}
\expandafter\def\csname GW230805_034249_MEETSFARTHRESHOLDVETOED\endcsname{\reviewed{}}
\expandafter\def\csname GW230806_204041_MEETSFARTHRESHOLDVETOED\endcsname{\reviewed{}}
\expandafter\def\csname GW230807_205045_MEETSFARTHRESHOLDVETOED\endcsname{\reviewed{}}
\expandafter\def\csname GW230811_032116_MEETSFARTHRESHOLDVETOED\endcsname{\reviewed{}}
\expandafter\def\csname GW230814_061920_MEETSFARTHRESHOLDVETOED\endcsname{\reviewed{}}
\expandafter\def\csname GW230814_230901_MEETSFARTHRESHOLDVETOED\endcsname{\reviewed{}}
\expandafter\def\csname GW230817_212349_MEETSFARTHRESHOLDVETOED\endcsname{\reviewed{}}
\expandafter\def\csname GW230819_171910_MEETSFARTHRESHOLDVETOED\endcsname{\reviewed{}}
\expandafter\def\csname GW230820_212515_MEETSFARTHRESHOLDVETOED\endcsname{\reviewed{}}
\expandafter\def\csname GW230822_230337_MEETSFARTHRESHOLDVETOED\endcsname{\reviewed{}}
\expandafter\def\csname GW230823_142524_MEETSFARTHRESHOLDVETOED\endcsname{\reviewed{}}
\expandafter\def\csname GW230824_033047_MEETSFARTHRESHOLDVETOED\endcsname{\reviewed{}}
\expandafter\def\csname GW230824_135331_MEETSFARTHRESHOLDVETOED\endcsname{\reviewed{}}
\expandafter\def\csname GW230825_041334_MEETSFARTHRESHOLDVETOED\endcsname{\reviewed{}}
\expandafter\def\csname GW230830_064744_MEETSFARTHRESHOLDVETOED\endcsname{\reviewed{}}
\expandafter\def\csname GW230831_015414_MEETSFARTHRESHOLDVETOED\endcsname{\reviewed{}}
\expandafter\def\csname GW230831_134621_MEETSFARTHRESHOLDVETOED\endcsname{\reviewed{}}
\expandafter\def\csname GW230902_122814_MEETSFARTHRESHOLDVETOED\endcsname{\reviewed{}}
\expandafter\def\csname GW230902_150325_MEETSFARTHRESHOLDVETOED\endcsname{\reviewed{}}
\expandafter\def\csname GW230902_172430_MEETSFARTHRESHOLDVETOED\endcsname{\reviewed{}}
\expandafter\def\csname GW230902_224555_MEETSFARTHRESHOLDVETOED\endcsname{\reviewed{}}
\expandafter\def\csname GW230904_051013_MEETSFARTHRESHOLDVETOED\endcsname{\reviewed{}}
\expandafter\def\csname GW230904_152545_MEETSFARTHRESHOLDVETOED\endcsname{\reviewed{}}
\expandafter\def\csname GW230911_195324_MEETSFARTHRESHOLDVETOED\endcsname{\reviewed{}}
\expandafter\def\csname GW230914_111401_MEETSFARTHRESHOLDVETOED\endcsname{\reviewed{}}
\expandafter\def\csname GW230919_215712_MEETSFARTHRESHOLDVETOED\endcsname{\reviewed{}}
\expandafter\def\csname GW230920_064709_MEETSFARTHRESHOLDVETOED\endcsname{\reviewed{}}
\expandafter\def\csname GW230920_071124_MEETSFARTHRESHOLDVETOED\endcsname{\reviewed{}}
\expandafter\def\csname GW230922_020344_MEETSFARTHRESHOLDVETOED\endcsname{\reviewed{}}
\expandafter\def\csname GW230922_040658_MEETSFARTHRESHOLDVETOED\endcsname{\reviewed{}}
\expandafter\def\csname GW230924_124453_MEETSFARTHRESHOLDVETOED\endcsname{\reviewed{}}
\expandafter\def\csname GW230925_143957_MEETSFARTHRESHOLDVETOED\endcsname{\reviewed{}}
\expandafter\def\csname GW230927_043729_MEETSFARTHRESHOLDVETOED\endcsname{\reviewed{}}
\expandafter\def\csname GW230927_153832_MEETSFARTHRESHOLDVETOED\endcsname{\reviewed{}}
\expandafter\def\csname GW230928_215827_MEETSFARTHRESHOLDVETOED\endcsname{\reviewed{}}
\expandafter\def\csname GW230930_110730_MEETSFARTHRESHOLDVETOED\endcsname{\reviewed{}}
\expandafter\def\csname GW231001_140220_MEETSFARTHRESHOLDVETOED\endcsname{\reviewed{}}
\expandafter\def\csname GW231002_143916_MEETSFARTHRESHOLDVETOED\endcsname{\reviewed{}}
\expandafter\def\csname GW231004_232346_MEETSFARTHRESHOLDVETOED\endcsname{\reviewed{}}
\expandafter\def\csname GW231005_021030_MEETSFARTHRESHOLDVETOED\endcsname{\reviewed{}}
\expandafter\def\csname GW231005_091549_MEETSFARTHRESHOLDVETOED\endcsname{\reviewed{}}
\expandafter\def\csname GW231005_144455_MEETSFARTHRESHOLDVETOED\endcsname{\reviewed{}}
\expandafter\def\csname GW231007_134720_MEETSFARTHRESHOLDVETOED\endcsname{\reviewed{}}
\expandafter\def\csname GW231008_142521_MEETSFARTHRESHOLDVETOED\endcsname{\reviewed{}}
\expandafter\def\csname GW231013_135504_MEETSFARTHRESHOLDVETOED\endcsname{\reviewed{}}
\expandafter\def\csname GW231014_040532_MEETSFARTHRESHOLDVETOED\endcsname{\reviewed{}}
\expandafter\def\csname GW231018_233037_MEETSFARTHRESHOLDVETOED\endcsname{\reviewed{}}
\expandafter\def\csname GW231020_142947_MEETSFARTHRESHOLDVETOED\endcsname{\reviewed{}}
\expandafter\def\csname GW231024_023603_MEETSFARTHRESHOLDVETOED\endcsname{\reviewed{}}
\expandafter\def\csname GW231025_142306_MEETSFARTHRESHOLDVETOED\endcsname{\reviewed{}}
\expandafter\def\csname GW231026_130704_MEETSFARTHRESHOLDVETOED\endcsname{\reviewed{}}
\expandafter\def\csname GW231028_153006_MEETSFARTHRESHOLDVETOED\endcsname{\reviewed{}}
\expandafter\def\csname GW231029_111508_MEETSFARTHRESHOLDVETOED\endcsname{\reviewed{}}
\expandafter\def\csname GW231102_052214_MEETSFARTHRESHOLDVETOED\endcsname{\reviewed{}}
\expandafter\def\csname GW231102_071736_MEETSFARTHRESHOLDVETOED\endcsname{\reviewed{}}
\expandafter\def\csname GW231102_232433_MEETSFARTHRESHOLDVETOED\endcsname{\reviewed{}}
\expandafter\def\csname GW231104_133418_MEETSFARTHRESHOLDVETOED\endcsname{\reviewed{}}
\expandafter\def\csname GW231108_125142_MEETSFARTHRESHOLDVETOED\endcsname{\reviewed{}}
\expandafter\def\csname GW231110_040320_MEETSFARTHRESHOLDVETOED\endcsname{\reviewed{}}
\expandafter\def\csname GW231113_062050_MEETSFARTHRESHOLDVETOED\endcsname{\reviewed{}}
\expandafter\def\csname GW231113_112825_MEETSFARTHRESHOLDVETOED\endcsname{\reviewed{}}
\expandafter\def\csname GW231113_122623_MEETSFARTHRESHOLDVETOED\endcsname{\reviewed{}}
\expandafter\def\csname GW231113_150041_MEETSFARTHRESHOLDVETOED\endcsname{\reviewed{}}
\expandafter\def\csname GW231113_200417_MEETSFARTHRESHOLDVETOED\endcsname{\reviewed{}}
\expandafter\def\csname GW231114_043211_MEETSFARTHRESHOLDVETOED\endcsname{\reviewed{}}
\expandafter\def\csname GW231118_005626_MEETSFARTHRESHOLDVETOED\endcsname{\reviewed{}}
\expandafter\def\csname GW231118_071402_MEETSFARTHRESHOLDVETOED\endcsname{\reviewed{}}
\expandafter\def\csname GW231118_090602_MEETSFARTHRESHOLDVETOED\endcsname{\reviewed{}}
\expandafter\def\csname GW231119_075248_MEETSFARTHRESHOLDVETOED\endcsname{\reviewed{}}
\expandafter\def\csname GW231120_022103_MEETSFARTHRESHOLDVETOED\endcsname{\reviewed{}}
\expandafter\def\csname GW231123_135430_MEETSFARTHRESHOLDVETOED\endcsname{\reviewed{}}
\expandafter\def\csname GW231126_010928_MEETSFARTHRESHOLDVETOED\endcsname{\reviewed{}}
\expandafter\def\csname GW231127_061546_MEETSFARTHRESHOLDVETOED\endcsname{\reviewed{}}
\expandafter\def\csname GW231127_165300_MEETSFARTHRESHOLDVETOED\endcsname{\reviewed{}}
\expandafter\def\csname GW231129_081745_MEETSFARTHRESHOLDVETOED\endcsname{\reviewed{}}
\expandafter\def\csname GW231204_090648_MEETSFARTHRESHOLDVETOED\endcsname{\reviewed{}}
\expandafter\def\csname GW231206_010629_MEETSFARTHRESHOLDVETOED\endcsname{\reviewed{}}
\expandafter\def\csname GW231206_233134_MEETSFARTHRESHOLDVETOED\endcsname{\reviewed{}}
\expandafter\def\csname GW231206_233901_MEETSFARTHRESHOLDVETOED\endcsname{\reviewed{}}
\expandafter\def\csname GW231213_111417_MEETSFARTHRESHOLDVETOED\endcsname{\reviewed{}}
\expandafter\def\csname GW231220_173406_MEETSFARTHRESHOLDVETOED\endcsname{\reviewed{}}
\expandafter\def\csname GW231221_135041_MEETSFARTHRESHOLDVETOED\endcsname{\reviewed{}}
\expandafter\def\csname GW231223_032836_MEETSFARTHRESHOLDVETOED\endcsname{\reviewed{}}
\expandafter\def\csname GW231223_075055_MEETSFARTHRESHOLDVETOED\endcsname{\reviewed{}}
\expandafter\def\csname GW231223_202619_MEETSFARTHRESHOLDVETOED\endcsname{\reviewed{}}
\expandafter\def\csname GW231224_024321_MEETSFARTHRESHOLDVETOED\endcsname{\reviewed{}}
\expandafter\def\csname GW231226_101520_MEETSFARTHRESHOLDVETOED\endcsname{\reviewed{}}
\expandafter\def\csname GW231230_170116_MEETSFARTHRESHOLDVETOED\endcsname{\reviewed{}}
\expandafter\def\csname GW231231_120147_MEETSFARTHRESHOLDVETOED\endcsname{\reviewed{}}
\expandafter\def\csname GW231231_154016_MEETSFARTHRESHOLDVETOED\endcsname{\reviewed{}}
\expandafter\def\csname GW240104_164932_MEETSFARTHRESHOLDVETOED\endcsname{\reviewed{}}
\expandafter\def\csname GW240105_151143_MEETSFARTHRESHOLDVETOED\endcsname{\reviewed{}}
\expandafter\def\csname GW240107_013215_MEETSFARTHRESHOLDVETOED\endcsname{\reviewed{}}
\expandafter\def\csname GW240109_050431_MEETSFARTHRESHOLDVETOED\endcsname{\reviewed{}}

\input{macros__pe_macros}
\input{macros__pe_macros_IMRPhenomXPHMST}
\input{macros__pe_macros_IMRPhenomXPNR}
\input{macros__pe_macros_SEOBNRFIVEPHM}
\DeclareRobustCommand{\spinoneSURSEVENDQFOURminus}[1]{\IfEqCase{#1}{{GW250205_215215}{0.40}{GW250207_115645}{0.04}{GW250208_035106}{0.34}{GW250226_224838}{0.33}{GW250227_001245}{0.37}{GW250326_015406}{0.42}{GW250629_121304}{0.43}{GW250701_203440}{0.20}{GW250701_231746}{0.13}{GW250712_142532}{0.36}{GW250717_090104}{0.45}{GW250726_082815}{0.32}{GW250727_180329}{0.50}{GW250727_200148}{0.31}{GW250813_021200}{0.34}{GW250827_012757}{0.34}{GW250830_032709}{0.36}{GW250904_033307}{0.31}{GW250904_102208}{0.34}{GW250912_064008}{0.52}{GW250927_173041}{0.44}{GW250929_002732}{0.39}{GW251013_024414}{0.36}{GW251018_152547}{0.56}{GW251021_032215}{0.40}{GW251031_185915}{0.34}{GW251105_125919}{0.25}{GW251108_191328}{0.32}{GW251116_232221}{0.21}{GW251117_213833}{0.30}}[\textcolor{red}{???}]}
\DeclareRobustCommand{\spinoneSURSEVENDQFOURmed}[1]{\IfEqCase{#1}{{GW250205_215215}{0.44}{GW250207_115645}{0.05}{GW250208_035106}{0.38}{GW250226_224838}{0.37}{GW250227_001245}{0.41}{GW250326_015406}{0.47}{GW250629_121304}{0.47}{GW250701_203440}{0.23}{GW250701_231746}{0.61}{GW250712_142532}{0.39}{GW250717_090104}{0.50}{GW250726_082815}{0.35}{GW250727_180329}{0.59}{GW250727_200148}{0.34}{GW250813_021200}{0.38}{GW250827_012757}{0.38}{GW250830_032709}{0.40}{GW250904_033307}{0.35}{GW250904_102208}{0.37}{GW250912_064008}{0.73}{GW250927_173041}{0.49}{GW250929_002732}{0.43}{GW251013_024414}{0.39}{GW251018_152547}{0.78}{GW251021_032215}{0.45}{GW251031_185915}{0.38}{GW251105_125919}{0.28}{GW251108_191328}{0.36}{GW251116_232221}{0.23}{GW251117_213833}{0.33}}[\textcolor{red}{???}]}
\DeclareRobustCommand{\spinoneSURSEVENDQFOURplus}[1]{\IfEqCase{#1}{{GW250205_215215}{0.48}{GW250207_115645}{0.14}{GW250208_035106}{0.52}{GW250226_224838}{0.52}{GW250227_001245}{0.50}{GW250326_015406}{0.45}{GW250629_121304}{0.46}{GW250701_203440}{0.43}{GW250701_231746}{0.12}{GW250712_142532}{0.50}{GW250717_090104}{0.44}{GW250726_082815}{0.53}{GW250727_180329}{0.34}{GW250727_200148}{0.53}{GW250813_021200}{0.45}{GW250827_012757}{0.51}{GW250830_032709}{0.48}{GW250904_033307}{0.50}{GW250904_102208}{0.52}{GW250912_064008}{0.23}{GW250927_173041}{0.45}{GW250929_002732}{0.50}{GW251013_024414}{0.52}{GW251018_152547}{0.20}{GW251021_032215}{0.48}{GW251031_185915}{0.51}{GW251105_125919}{0.55}{GW251108_191328}{0.52}{GW251116_232221}{0.52}{GW251117_213833}{0.54}}[\textcolor{red}{???}]}
\DeclareRobustCommand{\spintwoSURSEVENDQFOURminus}[1]{\IfEqCase{#1}{{GW250205_215215}{0.45}{GW250207_115645}{0.05}{GW250208_035106}{0.40}{GW250226_224838}{0.38}{GW250227_001245}{0.40}{GW250326_015406}{0.43}{GW250629_121304}{0.44}{GW250701_203440}{0.36}{GW250701_231746}{0.34}{GW250712_142532}{0.41}{GW250717_090104}{0.42}{GW250726_082815}{0.39}{GW250727_180329}{0.42}{GW250727_200148}{0.36}{GW250813_021200}{0.36}{GW250827_012757}{0.42}{GW250830_032709}{0.41}{GW250904_033307}{0.39}{GW250904_102208}{0.39}{GW250912_064008}{0.49}{GW250927_173041}{0.46}{GW250929_002732}{0.43}{GW251013_024414}{0.44}{GW251018_152547}{0.45}{GW251021_032215}{0.43}{GW251031_185915}{0.44}{GW251105_125919}{0.39}{GW251108_191328}{0.41}{GW251116_232221}{0.28}{GW251117_213833}{0.35}}[\textcolor{red}{???}]}
\DeclareRobustCommand{\spintwoSURSEVENDQFOURmed}[1]{\IfEqCase{#1}{{GW250205_215215}{0.50}{GW250207_115645}{0.06}{GW250208_035106}{0.45}{GW250226_224838}{0.42}{GW250227_001245}{0.45}{GW250326_015406}{0.48}{GW250629_121304}{0.49}{GW250701_203440}{0.39}{GW250701_231746}{0.38}{GW250712_142532}{0.46}{GW250717_090104}{0.47}{GW250726_082815}{0.43}{GW250727_180329}{0.46}{GW250727_200148}{0.40}{GW250813_021200}{0.40}{GW250827_012757}{0.47}{GW250830_032709}{0.46}{GW250904_033307}{0.43}{GW250904_102208}{0.43}{GW250912_064008}{0.55}{GW250927_173041}{0.51}{GW250929_002732}{0.48}{GW251013_024414}{0.48}{GW251018_152547}{0.50}{GW251021_032215}{0.48}{GW251031_185915}{0.49}{GW251105_125919}{0.43}{GW251108_191328}{0.46}{GW251116_232221}{0.31}{GW251117_213833}{0.39}}[\textcolor{red}{???}]}
\DeclareRobustCommand{\spintwoSURSEVENDQFOURplus}[1]{\IfEqCase{#1}{{GW250205_215215}{0.45}{GW250207_115645}{0.17}{GW250208_035106}{0.48}{GW250226_224838}{0.50}{GW250227_001245}{0.48}{GW250326_015406}{0.46}{GW250629_121304}{0.45}{GW250701_203440}{0.51}{GW250701_231746}{0.51}{GW250712_142532}{0.47}{GW250717_090104}{0.46}{GW250726_082815}{0.49}{GW250727_180329}{0.47}{GW250727_200148}{0.51}{GW250813_021200}{0.48}{GW250827_012757}{0.46}{GW250830_032709}{0.47}{GW250904_033307}{0.49}{GW250904_102208}{0.49}{GW250912_064008}{0.40}{GW250927_173041}{0.43}{GW250929_002732}{0.46}{GW251013_024414}{0.46}{GW251018_152547}{0.44}{GW251021_032215}{0.45}{GW251031_185915}{0.45}{GW251105_125919}{0.49}{GW251108_191328}{0.47}{GW251116_232221}{0.53}{GW251117_213833}{0.52}}[\textcolor{red}{???}]}
\DeclareRobustCommand{\chieffSURSEVENDQFOURminus}[1]{\IfEqCase{#1}{{GW250205_215215}{0.28}{GW250207_115645}{0.03}{GW250208_035106}{0.32}{GW250226_224838}{0.23}{GW250227_001245}{0.21}{GW250326_015406}{0.24}{GW250629_121304}{0.34}{GW250701_203440}{0.14}{GW250701_231746}{0.06}{GW250712_142532}{0.24}{GW250717_090104}{0.31}{GW250726_082815}{0.23}{GW250727_180329}{0.16}{GW250727_200148}{0.18}{GW250813_021200}{0.15}{GW250827_012757}{0.24}{GW250830_032709}{0.23}{GW250904_033307}{0.19}{GW250904_102208}{0.20}{GW250912_064008}{0.25}{GW250927_173041}{0.33}{GW250929_002732}{0.27}{GW251013_024414}{0.30}{GW251018_152547}{0.27}{GW251021_032215}{0.30}{GW251031_185915}{0.33}{GW251105_125919}{0.19}{GW251108_191328}{0.24}{GW251116_232221}{0.14}{GW251117_213833}{0.22}}[\textcolor{red}{???}]}
\DeclareRobustCommand{\chieffSURSEVENDQFOURmed}[1]{\IfEqCase{#1}{{GW250205_215215}{-0.15}{GW250207_115645}{0.01}{GW250208_035106}{-0.05}{GW250226_224838}{0.02}{GW250227_001245}{0.11}{GW250326_015406}{0.14}{GW250629_121304}{-0.09}{GW250701_203440}{0.01}{GW250701_231746}{0.30}{GW250712_142532}{0.11}{GW250717_090104}{-0.04}{GW250726_082815}{0.03}{GW250727_180329}{0.10}{GW250727_200148}{0.07}{GW250813_021200}{-0.18}{GW250827_012757}{-0.12}{GW250830_032709}{0.17}{GW250904_033307}{0.11}{GW250904_102208}{0.07}{GW250912_064008}{0.38}{GW250927_173041}{-0.16}{GW250929_002732}{-0.03}{GW251013_024414}{-0.01}{GW251018_152547}{0.37}{GW251021_032215}{0.12}{GW251031_185915}{-0.05}{GW251105_125919}{0.02}{GW251108_191328}{0.05}{GW251116_232221}{-0.00}{GW251117_213833}{-0.01}}[\textcolor{red}{???}]}
\DeclareRobustCommand{\chieffSURSEVENDQFOURplus}[1]{\IfEqCase{#1}{{GW250205_215215}{0.24}{GW250207_115645}{0.03}{GW250208_035106}{0.25}{GW250226_224838}{0.22}{GW250227_001245}{0.22}{GW250326_015406}{0.23}{GW250629_121304}{0.28}{GW250701_203440}{0.14}{GW250701_231746}{0.06}{GW250712_142532}{0.23}{GW250717_090104}{0.27}{GW250726_082815}{0.22}{GW250727_180329}{0.16}{GW250727_200148}{0.19}{GW250813_021200}{0.13}{GW250827_012757}{0.21}{GW250830_032709}{0.25}{GW250904_033307}{0.19}{GW250904_102208}{0.20}{GW250912_064008}{0.21}{GW250927_173041}{0.29}{GW250929_002732}{0.25}{GW251013_024414}{0.30}{GW251018_152547}{0.20}{GW251021_032215}{0.29}{GW251031_185915}{0.25}{GW251105_125919}{0.19}{GW251108_191328}{0.24}{GW251116_232221}{0.12}{GW251117_213833}{0.20}}[\textcolor{red}{???}]}
\DeclareRobustCommand{\chipSURSEVENDQFOURminus}[1]{\IfEqCase{#1}{{GW250205_215215}{0.32}{GW250207_115645}{0.04}{GW250208_035106}{0.30}{GW250226_224838}{0.33}{GW250227_001245}{0.30}{GW250326_015406}{0.33}{GW250629_121304}{0.34}{GW250701_203440}{0.24}{GW250701_231746}{0.17}{GW250712_142532}{0.30}{GW250717_090104}{0.37}{GW250726_082815}{0.31}{GW250727_180329}{0.41}{GW250727_200148}{0.30}{GW250813_021200}{0.27}{GW250827_012757}{0.30}{GW250830_032709}{0.23}{GW250904_033307}{0.28}{GW250904_102208}{0.31}{GW250912_064008}{0.31}{GW250927_173041}{0.32}{GW250929_002732}{0.33}{GW251013_024414}{0.32}{GW251018_152547}{0.33}{GW251021_032215}{0.31}{GW251031_185915}{0.25}{GW251105_125919}{0.25}{GW251108_191328}{0.30}{GW251116_232221}{0.24}{GW251117_213833}{0.30}}[\textcolor{red}{???}]}
\DeclareRobustCommand{\chipSURSEVENDQFOURmed}[1]{\IfEqCase{#1}{{GW250205_215215}{0.44}{GW250207_115645}{0.05}{GW250208_035106}{0.39}{GW250226_224838}{0.42}{GW250227_001245}{0.40}{GW250326_015406}{0.45}{GW250629_121304}{0.44}{GW250701_203440}{0.31}{GW250701_231746}{0.48}{GW250712_142532}{0.41}{GW250717_090104}{0.49}{GW250726_082815}{0.40}{GW250727_180329}{0.57}{GW250727_200148}{0.39}{GW250813_021200}{0.40}{GW250827_012757}{0.40}{GW250830_032709}{0.31}{GW250904_033307}{0.38}{GW250904_102208}{0.40}{GW250912_064008}{0.49}{GW250927_173041}{0.44}{GW250929_002732}{0.44}{GW251013_024414}{0.42}{GW251018_152547}{0.50}{GW251021_032215}{0.43}{GW251031_185915}{0.34}{GW251105_125919}{0.32}{GW251108_191328}{0.39}{GW251116_232221}{0.30}{GW251117_213833}{0.38}}[\textcolor{red}{???}]}
\DeclareRobustCommand{\chipSURSEVENDQFOURplus}[1]{\IfEqCase{#1}{{GW250205_215215}{0.40}{GW250207_115645}{0.14}{GW250208_035106}{0.44}{GW250226_224838}{0.42}{GW250227_001245}{0.43}{GW250326_015406}{0.39}{GW250629_121304}{0.41}{GW250701_203440}{0.35}{GW250701_231746}{0.15}{GW250712_142532}{0.43}{GW250717_090104}{0.39}{GW250726_082815}{0.44}{GW250727_180329}{0.34}{GW250727_200148}{0.44}{GW250813_021200}{0.34}{GW250827_012757}{0.42}{GW250830_032709}{0.43}{GW250904_033307}{0.42}{GW250904_102208}{0.45}{GW250912_064008}{0.34}{GW250927_173041}{0.41}{GW250929_002732}{0.43}{GW251013_024414}{0.43}{GW251018_152547}{0.31}{GW251021_032215}{0.41}{GW251031_185915}{0.46}{GW251105_125919}{0.46}{GW251108_191328}{0.44}{GW251116_232221}{0.44}{GW251117_213833}{0.44}}[\textcolor{red}{???}]}
\DeclareRobustCommand{\chirpmassdetSURSEVENDQFOURminus}[1]{\IfEqCase{#1}{{GW250205_215215}{3.8}{GW250207_115645}{0.29}{GW250208_035106}{10.5}{GW250226_224838}{5.2}{GW250227_001245}{4.1}{GW250326_015406}{9.2}{GW250629_121304}{20}{GW250701_203440}{2.1}{GW250701_231746}{0.49}{GW250712_142532}{5.6}{GW250717_090104}{9.2}{GW250726_082815}{10.0}{GW250727_180329}{2.2}{GW250727_200148}{4.5}{GW250813_021200}{1.8}{GW250827_012757}{4.0}{GW250830_032709}{15}{GW250904_033307}{2.4}{GW250904_102208}{5.3}{GW250912_064008}{13.6}{GW250927_173041}{8.4}{GW250929_002732}{6.9}{GW251013_024414}{9.7}{GW251018_152547}{15.2}{GW251021_032215}{14}{GW251031_185915}{14}{GW251105_125919}{4.6}{GW251108_191328}{4.4}{GW251116_232221}{1.9}{GW251117_213833}{5.3}}[\textcolor{red}{???}]}
\DeclareRobustCommand{\chirpmassdetSURSEVENDQFOURmed}[1]{\IfEqCase{#1}{{GW250205_215215}{32.9}{GW250207_115645}{29.81}{GW250208_035106}{56.0}{GW250226_224838}{45.3}{GW250227_001245}{37.0}{GW250326_015406}{51.1}{GW250629_121304}{86}{GW250701_203440}{32.8}{GW250701_231746}{24.00}{GW250712_142532}{43.1}{GW250717_090104}{56.5}{GW250726_082815}{61.3}{GW250727_180329}{32.8}{GW250727_200148}{42.1}{GW250813_021200}{31.1}{GW250827_012757}{39.8}{GW250830_032709}{61}{GW250904_033307}{33.2}{GW250904_102208}{42.7}{GW250912_064008}{75.4}{GW250927_173041}{49.2}{GW250929_002732}{44.2}{GW251013_024414}{71.3}{GW251018_152547}{76.0}{GW251021_032215}{86}{GW251031_185915}{62}{GW251105_125919}{39.0}{GW251108_191328}{37.3}{GW251116_232221}{35.9}{GW251117_213833}{43.4}}[\textcolor{red}{???}]}
\DeclareRobustCommand{\chirpmassdetSURSEVENDQFOURplus}[1]{\IfEqCase{#1}{{GW250205_215215}{3.7}{GW250207_115645}{0.29}{GW250208_035106}{8.3}{GW250226_224838}{5.7}{GW250227_001245}{4.8}{GW250326_015406}{7.6}{GW250629_121304}{20}{GW250701_203440}{2.0}{GW250701_231746}{0.46}{GW250712_142532}{5.7}{GW250717_090104}{8.8}{GW250726_082815}{8.1}{GW250727_180329}{2.4}{GW250727_200148}{5.2}{GW250813_021200}{1.5}{GW250827_012757}{4.1}{GW250830_032709}{15}{GW250904_033307}{3.0}{GW250904_102208}{5.3}{GW250912_064008}{8.2}{GW250927_173041}{11.3}{GW250929_002732}{7.5}{GW251013_024414}{8.3}{GW251018_152547}{8.9}{GW251021_032215}{11}{GW251031_185915}{12}{GW251105_125919}{4.8}{GW251108_191328}{5.0}{GW251116_232221}{1.9}{GW251117_213833}{4.8}}[\textcolor{red}{???}]}
\DeclareRobustCommand{\chirpmasssourceSURSEVENDQFOURminus}[1]{\IfEqCase{#1}{{GW250205_215215}{3.4}{GW250207_115645}{0.70}{GW250208_035106}{5.1}{GW250226_224838}{4.4}{GW250227_001245}{3.2}{GW250326_015406}{4.6}{GW250629_121304}{10}{GW250701_203440}{2.4}{GW250701_231746}{0.74}{GW250712_142532}{4.3}{GW250717_090104}{6.0}{GW250726_082815}{7.8}{GW250727_180329}{1.6}{GW250727_200148}{3.3}{GW250813_021200}{2.6}{GW250827_012757}{3.2}{GW250830_032709}{7.5}{GW250904_033307}{2.4}{GW250904_102208}{3.2}{GW250912_064008}{7.5}{GW250927_173041}{4.7}{GW250929_002732}{4.6}{GW251013_024414}{8.1}{GW251018_152547}{7.4}{GW251021_032215}{9.2}{GW251031_185915}{7.3}{GW251105_125919}{3.5}{GW251108_191328}{3.7}{GW251116_232221}{2.2}{GW251117_213833}{4.2}}[\textcolor{red}{???}]}
\DeclareRobustCommand{\chirpmasssourceSURSEVENDQFOURmed}[1]{\IfEqCase{#1}{{GW250205_215215}{22.6}{GW250207_115645}{28.61}{GW250208_035106}{31.0}{GW250226_224838}{28.7}{GW250227_001245}{26.8}{GW250326_015406}{27.5}{GW250629_121304}{48}{GW250701_203440}{27.3}{GW250701_231746}{21.73}{GW250712_142532}{29.9}{GW250717_090104}{30.8}{GW250726_082815}{39.3}{GW250727_180329}{23.1}{GW250727_200148}{33.0}{GW250813_021200}{27.3}{GW250827_012757}{26.8}{GW250830_032709}{36.9}{GW250904_033307}{21.0}{GW250904_102208}{29.2}{GW250912_064008}{49.9}{GW250927_173041}{27.9}{GW250929_002732}{26.0}{GW251013_024414}{43.8}{GW251018_152547}{41.9}{GW251021_032215}{45.8}{GW251031_185915}{43.0}{GW251105_125919}{26.9}{GW251108_191328}{24.1}{GW251116_232221}{26.3}{GW251117_213833}{29.4}}[\textcolor{red}{???}]}
\DeclareRobustCommand{\chirpmasssourceSURSEVENDQFOURplus}[1]{\IfEqCase{#1}{{GW250205_215215}{4.0}{GW250207_115645}{0.41}{GW250208_035106}{7.8}{GW250226_224838}{6.1}{GW250227_001245}{4.5}{GW250326_015406}{7.0}{GW250629_121304}{15}{GW250701_203440}{2.9}{GW250701_231746}{0.97}{GW250712_142532}{6.4}{GW250717_090104}{9.0}{GW250726_082815}{9.6}{GW250727_180329}{3.7}{GW250727_200148}{4.0}{GW250813_021200}{1.4}{GW250827_012757}{4.5}{GW250830_032709}{13.2}{GW250904_033307}{3.9}{GW250904_102208}{4.4}{GW250912_064008}{8.5}{GW250927_173041}{7.2}{GW250929_002732}{6.2}{GW251013_024414}{8.8}{GW251018_152547}{10.3}{GW251021_032215}{13.5}{GW251031_185915}{7.7}{GW251105_125919}{4.9}{GW251108_191328}{4.4}{GW251116_232221}{3.3}{GW251117_213833}{5.8}}[\textcolor{red}{???}]}
\DeclareRobustCommand{\comovingdistSURSEVENDQFOURminus}[1]{\IfEqCase{#1}{{GW250205_215215}{706}{GW250207_115645}{49}{GW250208_035106}{990}{GW250226_224838}{870}{GW250227_001245}{567}{GW250326_015406}{1111}{GW250629_121304}{1165}{GW250701_203440}{379}{GW250701_231746}{184}{GW250712_142532}{809}{GW250717_090104}{1226}{GW250726_082815}{974}{GW250727_180329}{627}{GW250727_200148}{384}{GW250813_021200}{99}{GW250827_012757}{688}{GW250830_032709}{1053}{GW250904_033307}{828}{GW250904_102208}{559}{GW250912_064008}{638}{GW250927_173041}{1056}{GW250929_002732}{946}{GW251013_024414}{841}{GW251018_152547}{933}{GW251021_032215}{1226}{GW251031_185915}{615}{GW251105_125919}{639}{GW251108_191328}{802}{GW251116_232221}{578}{GW251117_213833}{790}}[\textcolor{red}{???}]}
\DeclareRobustCommand{\comovingdistSURSEVENDQFOURmed}[1]{\IfEqCase{#1}{{GW250205_215215}{1764}{GW250207_115645}{180}{GW250208_035106}{2799}{GW250226_224838}{2189}{GW250227_001245}{1506}{GW250326_015406}{2971}{GW250629_121304}{2787}{GW250701_203440}{845}{GW250701_231746}{453}{GW250712_142532}{1735}{GW250717_090104}{2915}{GW250726_082815}{2071}{GW250727_180329}{1667}{GW250727_200148}{1148}{GW250813_021200}{580}{GW250827_012757}{1881}{GW250830_032709}{2293}{GW250904_033307}{2229}{GW250904_102208}{1780}{GW250912_064008}{1909}{GW250927_173041}{2752}{GW250929_002732}{2524}{GW251013_024414}{2323}{GW251018_152547}{2788}{GW251021_032215}{3017}{GW251031_185915}{1652}{GW251105_125919}{1756}{GW251108_191328}{2107}{GW251116_232221}{1487}{GW251117_213833}{1840}}[\textcolor{red}{???}]}
\DeclareRobustCommand{\comovingdistSURSEVENDQFOURplus}[1]{\IfEqCase{#1}{{GW250205_215215}{820}{GW250207_115645}{106}{GW250208_035106}{873}{GW250226_224838}{797}{GW250227_001245}{519}{GW250326_015406}{883}{GW250629_121304}{1106}{GW250701_203440}{368}{GW250701_231746}{125}{GW250712_142532}{708}{GW250717_090104}{1093}{GW250726_082815}{1085}{GW250727_180329}{301}{GW250727_200148}{327}{GW250813_021200}{398}{GW250827_012757}{609}{GW250830_032709}{1178}{GW250904_033307}{628}{GW250904_102208}{560}{GW250912_064008}{591}{GW250927_173041}{974}{GW250929_002732}{1045}{GW251013_024414}{993}{GW251018_152547}{827}{GW251021_032215}{1093}{GW251031_185915}{894}{GW251105_125919}{598}{GW251108_191328}{859}{GW251116_232221}{394}{GW251117_213833}{692}}[\textcolor{red}{???}]}
\DeclareRobustCommand{\costiltoneSURSEVENDQFOURminus}[1]{\IfEqCase{#1}{{GW250205_215215}{0.54}{GW250207_115645}{1.01}{GW250208_035106}{0.73}{GW250226_224838}{0.93}{GW250227_001245}{1.00}{GW250326_015406}{1.02}{GW250629_121304}{0.63}{GW250701_203440}{0.85}{GW250701_231746}{0.16}{GW250712_142532}{1.01}{GW250717_090104}{0.78}{GW250726_082815}{0.92}{GW250727_180329}{0.74}{GW250727_200148}{1.00}{GW250813_021200}{0.40}{GW250827_012757}{0.58}{GW250830_032709}{1.03}{GW250904_033307}{1.02}{GW250904_102208}{0.95}{GW250912_064008}{0.68}{GW250927_173041}{0.55}{GW250929_002732}{0.88}{GW251013_024414}{0.90}{GW251018_152547}{0.54}{GW251021_032215}{1.09}{GW251031_185915}{0.65}{GW251105_125919}{0.91}{GW251108_191328}{0.95}{GW251116_232221}{0.92}{GW251117_213833}{0.84}}[\textcolor{red}{???}]}
\DeclareRobustCommand{\costiltoneSURSEVENDQFOURmed}[1]{\IfEqCase{#1}{{GW250205_215215}{-0.40}{GW250207_115645}{0.18}{GW250208_035106}{-0.18}{GW250226_224838}{0.11}{GW250227_001245}{0.31}{GW250326_015406}{0.36}{GW250629_121304}{-0.31}{GW250701_203440}{0.01}{GW250701_231746}{0.61}{GW250712_142532}{0.26}{GW250717_090104}{-0.10}{GW250726_082815}{0.09}{GW250727_180329}{0.19}{GW250727_200148}{0.24}{GW250813_021200}{-0.55}{GW250827_012757}{-0.36}{GW250830_032709}{0.55}{GW250904_033307}{0.31}{GW250904_102208}{0.21}{GW250912_064008}{0.73}{GW250927_173041}{-0.40}{GW250929_002732}{0.01}{GW251013_024414}{0.04}{GW251018_152547}{0.72}{GW251021_032215}{0.35}{GW251031_185915}{-0.27}{GW251105_125919}{0.08}{GW251108_191328}{0.12}{GW251116_232221}{0.10}{GW251117_213833}{-0.03}}[\textcolor{red}{???}]}
\DeclareRobustCommand{\costiltoneSURSEVENDQFOURplus}[1]{\IfEqCase{#1}{{GW250205_215215}{1.08}{GW250207_115645}{0.74}{GW250208_035106}{1.01}{GW250226_224838}{0.77}{GW250227_001245}{0.60}{GW250326_015406}{0.57}{GW250629_121304}{1.04}{GW250701_203440}{0.83}{GW250701_231746}{0.17}{GW250712_142532}{0.66}{GW250717_090104}{0.92}{GW250726_082815}{0.79}{GW250727_180329}{0.55}{GW250727_200148}{0.67}{GW250813_021200}{1.08}{GW250827_012757}{1.05}{GW250830_032709}{0.41}{GW250904_033307}{0.61}{GW250904_102208}{0.69}{GW250912_064008}{0.25}{GW250927_173041}{1.11}{GW250929_002732}{0.85}{GW251013_024414}{0.84}{GW251018_152547}{0.24}{GW251021_032215}{0.59}{GW251031_185915}{1.02}{GW251105_125919}{0.80}{GW251108_191328}{0.77}{GW251116_232221}{0.79}{GW251117_213833}{0.88}}[\textcolor{red}{???}]}
\DeclareRobustCommand{\costilttwoSURSEVENDQFOURminus}[1]{\IfEqCase{#1}{{GW250205_215215}{0.64}{GW250207_115645}{1.00}{GW250208_035106}{0.80}{GW250226_224838}{0.86}{GW250227_001245}{1.03}{GW250326_015406}{1.07}{GW250629_121304}{0.79}{GW250701_203440}{0.89}{GW250701_231746}{0.92}{GW250712_142532}{1.07}{GW250717_090104}{0.81}{GW250726_082815}{0.91}{GW250727_180329}{1.01}{GW250727_200148}{0.98}{GW250813_021200}{0.54}{GW250827_012757}{0.67}{GW250830_032709}{1.03}{GW250904_033307}{1.06}{GW250904_102208}{0.99}{GW250912_064008}{1.17}{GW250927_173041}{0.65}{GW250929_002732}{0.70}{GW251013_024414}{0.82}{GW251018_152547}{1.06}{GW251021_032215}{1.04}{GW251031_185915}{0.91}{GW251105_125919}{0.93}{GW251108_191328}{0.99}{GW251116_232221}{0.78}{GW251117_213833}{0.86}}[\textcolor{red}{???}]}
\DeclareRobustCommand{\costilttwoSURSEVENDQFOURmed}[1]{\IfEqCase{#1}{{GW250205_215215}{-0.29}{GW250207_115645}{0.16}{GW250208_035106}{-0.11}{GW250226_224838}{-0.03}{GW250227_001245}{0.20}{GW250326_015406}{0.25}{GW250629_121304}{-0.11}{GW250701_203440}{0.05}{GW250701_231746}{0.06}{GW250712_142532}{0.28}{GW250717_090104}{-0.09}{GW250726_082815}{0.04}{GW250727_180329}{0.18}{GW250727_200148}{0.14}{GW250813_021200}{-0.38}{GW250827_012757}{-0.26}{GW250830_032709}{0.19}{GW250904_033307}{0.25}{GW250904_102208}{0.14}{GW250912_064008}{0.46}{GW250927_173041}{-0.29}{GW250929_002732}{-0.22}{GW251013_024414}{-0.09}{GW251018_152547}{0.24}{GW251021_032215}{0.19}{GW251031_185915}{0.04}{GW251105_125919}{0.06}{GW251108_191328}{0.15}{GW251116_232221}{-0.12}{GW251117_213833}{-0.02}}[\textcolor{red}{???}]}
\DeclareRobustCommand{\costilttwoSURSEVENDQFOURplus}[1]{\IfEqCase{#1}{{GW250205_215215}{1.06}{GW250207_115645}{0.74}{GW250208_035106}{0.97}{GW250226_224838}{0.89}{GW250227_001245}{0.72}{GW250326_015406}{0.67}{GW250629_121304}{0.97}{GW250701_203440}{0.79}{GW250701_231746}{0.83}{GW250712_142532}{0.66}{GW250717_090104}{0.95}{GW250726_082815}{0.85}{GW250727_180329}{0.73}{GW250727_200148}{0.76}{GW250813_021200}{1.08}{GW250827_012757}{1.06}{GW250830_032709}{0.74}{GW250904_033307}{0.68}{GW250904_102208}{0.76}{GW250912_064008}{0.50}{GW250927_173041}{1.10}{GW250929_002732}{1.04}{GW251013_024414}{0.95}{GW251018_152547}{0.69}{GW251021_032215}{0.73}{GW251031_185915}{0.85}{GW251105_125919}{0.83}{GW251108_191328}{0.77}{GW251116_232221}{0.94}{GW251117_213833}{0.89}}[\textcolor{red}{???}]}
\DeclareRobustCommand{\decSURSEVENDQFOURminus}[1]{\IfEqCase{#1}{{GW250205_215215}{0.35157}{GW250207_115645}{0.03604}{GW250208_035106}{1.60645}{GW250226_224838}{0.85390}{GW250227_001245}{0.14747}{GW250326_015406}{0.61643}{GW250629_121304}{0.34257}{GW250701_203440}{1.05600}{GW250701_231746}{1.05709}{GW250712_142532}{0.27707}{GW250717_090104}{1.09700}{GW250726_082815}{1.82617}{GW250727_180329}{0.23398}{GW250727_200148}{0.02889}{GW250813_021200}{0.04642}{GW250827_012757}{0.83970}{GW250830_032709}{0.61288}{GW250904_033307}{0.71747}{GW250904_102208}{0.34877}{GW250912_064008}{0.64956}{GW250927_173041}{0.74616}{GW250929_002732}{0.98791}{GW251013_024414}{1.13962}{GW251018_152547}{1.00839}{GW251021_032215}{1.11256}{GW251031_185915}{0.28432}{GW251105_125919}{0.13552}{GW251108_191328}{1.05951}{GW251116_232221}{1.37841}{GW251117_213833}{0.50586}}[\textcolor{red}{???}]}
\DeclareRobustCommand{\decSURSEVENDQFOURmed}[1]{\IfEqCase{#1}{{GW250205_215215}{-0.94792}{GW250207_115645}{0.63648}{GW250208_035106}{1.01954}{GW250226_224838}{-0.61697}{GW250227_001245}{0.10876}{GW250326_015406}{-0.16402}{GW250629_121304}{-0.28798}{GW250701_203440}{-0.01424}{GW250701_231746}{0.06634}{GW250712_142532}{0.94792}{GW250717_090104}{-0.23092}{GW250726_082815}{1.20547}{GW250727_180329}{0.29081}{GW250727_200148}{-0.61966}{GW250813_021200}{1.29447}{GW250827_012757}{-0.31282}{GW250830_032709}{-0.60093}{GW250904_033307}{-0.13935}{GW250904_102208}{0.22126}{GW250912_064008}{0.36700}{GW250927_173041}{0.52949}{GW250929_002732}{-0.07814}{GW251013_024414}{0.65803}{GW251018_152547}{0.25404}{GW251021_032215}{-0.08272}{GW251031_185915}{0.64119}{GW251105_125919}{-0.28104}{GW251108_191328}{-0.00549}{GW251116_232221}{0.46707}{GW251117_213833}{-0.95475}}[\textcolor{red}{???}]}
\DeclareRobustCommand{\decSURSEVENDQFOURplus}[1]{\IfEqCase{#1}{{GW250205_215215}{0.98892}{GW250207_115645}{0.03461}{GW250208_035106}{0.46301}{GW250226_224838}{0.75670}{GW250227_001245}{0.18166}{GW250326_015406}{1.24584}{GW250629_121304}{0.84352}{GW250701_203440}{1.05663}{GW250701_231746}{0.95345}{GW250712_142532}{0.10779}{GW250717_090104}{1.06692}{GW250726_082815}{0.10053}{GW250727_180329}{0.24640}{GW250727_200148}{0.03046}{GW250813_021200}{0.05290}{GW250827_012757}{0.88005}{GW250830_032709}{1.62072}{GW250904_033307}{1.11216}{GW250904_102208}{0.26898}{GW250912_064008}{0.45411}{GW250927_173041}{0.22274}{GW250929_002732}{0.96318}{GW251013_024414}{0.64682}{GW251018_152547}{0.67541}{GW251021_032215}{1.09099}{GW251031_185915}{0.43728}{GW251105_125919}{0.48987}{GW251108_191328}{0.64116}{GW251116_232221}{0.47867}{GW251117_213833}{1.11240}}[\textcolor{red}{???}]}
\DeclareRobustCommand{\geocenttimeSURSEVENDQFOURminus}[1]{\IfEqCase{#1}{{GW250205_215215}{0.0}{GW250207_115645}{0.0}{GW250208_035106}{0.0}{GW250226_224838}{0.0}{GW250227_001245}{0.0}{GW250326_015406}{0.0}{GW250629_121304}{0.0}{GW250701_203440}{0.0}{GW250701_231746}{0.0}{GW250712_142532}{0.0}{GW250717_090104}{0.0}{GW250726_082815}{0.0}{GW250727_180329}{0.0}{GW250727_200148}{0.0}{GW250813_021200}{0.0}{GW250827_012757}{0.0}{GW250830_032709}{0.0}{GW250904_033307}{0.0}{GW250904_102208}{0.0}{GW250912_064008}{0.0}{GW250927_173041}{0.0}{GW250929_002732}{0.0}{GW251013_024414}{0.0}{GW251018_152547}{0.0}{GW251021_032215}{0.0}{GW251031_185915}{0.0}{GW251105_125919}{0.0}{GW251108_191328}{0.0}{GW251116_232221}{0.0}{GW251117_213833}{0.0}}[\textcolor{red}{???}]}
\DeclareRobustCommand{\geocenttimeSURSEVENDQFOURmed}[1]{\IfEqCase{#1}{{GW250205_215215}{1422827553.9}{GW250207_115645}{1422964623.3}{GW250208_035106}{1423021884.8}{GW250226_224838}{1424645336.7}{GW250227_001245}{1424650383.5}{GW250326_015406}{1426989264.1}{GW250629_121304}{1435234402.4}{GW250701_203440}{1435437298.9}{GW250701_231746}{1435447084.9}{GW250712_142532}{1436365550.3}{GW250717_090104}{1436778082.0}{GW250726_082815}{1437553713.4}{GW250727_180329}{1437674627.7}{GW250727_200148}{1437681726.5}{GW250813_021200}{1439086338.5}{GW250827_012757}{1440293295.5}{GW250830_032709}{1440559647.0}{GW250904_033307}{1440992005.7}{GW250904_102208}{1441016546.0}{GW250912_064008}{1441694426.8}{GW250927_173041}{1443029459.7}{GW250929_002732}{1443140870.4}{GW251013_024414}{1444358672.3}{GW251018_152547}{1444836365.0}{GW251021_032215}{1445052153.2}{GW251031_185915}{1445972373.9}{GW251105_125919}{1446382777.9}{GW251108_191328}{1446664426.5}{GW251116_232221}{1447370559.8}{GW251117_213833}{1447450731.1}}[\textcolor{red}{???}]}
\DeclareRobustCommand{\geocenttimeSURSEVENDQFOURplus}[1]{\IfEqCase{#1}{{GW250205_215215}{0.0}{GW250207_115645}{0.0}{GW250208_035106}{0.0}{GW250226_224838}{0.0}{GW250227_001245}{0.0}{GW250326_015406}{0.0}{GW250629_121304}{0.0}{GW250701_203440}{0.0}{GW250701_231746}{0.0}{GW250712_142532}{0.0}{GW250717_090104}{0.0}{GW250726_082815}{0.0}{GW250727_180329}{0.0}{GW250727_200148}{0.0}{GW250813_021200}{0.0}{GW250827_012757}{0.0}{GW250830_032709}{0.0}{GW250904_033307}{0.0}{GW250904_102208}{0.0}{GW250912_064008}{0.0}{GW250927_173041}{0.0}{GW250929_002732}{0.0}{GW251013_024414}{0.0}{GW251018_152547}{0.0}{GW251021_032215}{0.0}{GW251031_185915}{0.0}{GW251105_125919}{0.0}{GW251108_191328}{0.0}{GW251116_232221}{0.0}{GW251117_213833}{0.0}}[\textcolor{red}{???}]}
\DeclareRobustCommand{\iotaSURSEVENDQFOURminus}[1]{\IfEqCase{#1}{{GW250205_215215}{1.25}{GW250207_115645}{0.36}{GW250208_035106}{1.09}{GW250226_224838}{1.90}{GW250227_001245}{0.69}{GW250326_015406}{1.38}{GW250629_121304}{1.51}{GW250701_203440}{1.65}{GW250701_231746}{0.36}{GW250712_142532}{1.09}{GW250717_090104}{1.12}{GW250726_082815}{1.84}{GW250727_180329}{1.90}{GW250727_200148}{0.54}{GW250813_021200}{0.98}{GW250827_012757}{1.72}{GW250830_032709}{1.20}{GW250904_033307}{0.75}{GW250904_102208}{0.50}{GW250912_064008}{2.05}{GW250927_173041}{1.21}{GW250929_002732}{1.17}{GW251013_024414}{1.26}{GW251018_152547}{1.67}{GW251021_032215}{1.79}{GW251031_185915}{1.29}{GW251105_125919}{1.07}{GW251108_191328}{0.57}{GW251116_232221}{0.91}{GW251117_213833}{1.14}}[\textcolor{red}{???}]}
\DeclareRobustCommand{\iotaSURSEVENDQFOURmed}[1]{\IfEqCase{#1}{{GW250205_215215}{1.59}{GW250207_115645}{1.19}{GW250208_035106}{1.35}{GW250226_224838}{2.21}{GW250227_001245}{0.91}{GW250326_015406}{1.63}{GW250629_121304}{1.85}{GW250701_203440}{2.02}{GW250701_231746}{1.16}{GW250712_142532}{2.33}{GW250717_090104}{1.39}{GW250726_082815}{2.14}{GW250727_180329}{2.34}{GW250727_200148}{2.56}{GW250813_021200}{1.38}{GW250827_012757}{2.05}{GW250830_032709}{1.59}{GW250904_033307}{0.97}{GW250904_102208}{0.70}{GW250912_064008}{2.46}{GW250927_173041}{1.53}{GW250929_002732}{1.51}{GW251013_024414}{1.70}{GW251018_152547}{2.18}{GW251021_032215}{2.04}{GW251031_185915}{1.88}{GW251105_125919}{1.37}{GW251108_191328}{0.76}{GW251116_232221}{1.17}{GW251117_213833}{1.43}}[\textcolor{red}{???}]}
\DeclareRobustCommand{\iotaSURSEVENDQFOURplus}[1]{\IfEqCase{#1}{{GW250205_215215}{1.23}{GW250207_115645}{0.14}{GW250208_035106}{1.50}{GW250226_224838}{0.71}{GW250227_001245}{1.88}{GW250326_015406}{1.26}{GW250629_121304}{1.01}{GW250701_203440}{0.78}{GW250701_231746}{1.19}{GW250712_142532}{0.61}{GW250717_090104}{1.46}{GW250726_082815}{0.77}{GW250727_180329}{0.55}{GW250727_200148}{0.42}{GW250813_021200}{0.71}{GW250827_012757}{0.83}{GW250830_032709}{1.16}{GW250904_033307}{1.87}{GW250904_102208}{1.92}{GW250912_064008}{0.49}{GW250927_173041}{1.28}{GW250929_002732}{1.30}{GW251013_024414}{1.06}{GW251018_152547}{0.58}{GW251021_032215}{0.87}{GW251031_185915}{0.79}{GW251105_125919}{1.42}{GW251108_191328}{1.95}{GW251116_232221}{1.70}{GW251117_213833}{1.40}}[\textcolor{red}{???}]}
\DeclareRobustCommand{\loglikelihoodSURSEVENDQFOURminus}[1]{\IfEqCase{#1}{{GW250205_215215}{4.6}{GW250207_115645}{6.8}{GW250208_035106}{4.3}{GW250226_224838}{4.4}{GW250227_001245}{4.7}{GW250326_015406}{4.3}{GW250629_121304}{4.2}{GW250701_203440}{4.3}{GW250701_231746}{4.7}{GW250712_142532}{5.2}{GW250717_090104}{4.2}{GW250726_082815}{5.0}{GW250727_180329}{5.6}{GW250727_200148}{4.1}{GW250813_021200}{5.1}{GW250827_012757}{4.2}{GW250830_032709}{4.6}{GW250904_033307}{4.5}{GW250904_102208}{4.3}{GW250912_064008}{4.6}{GW250927_173041}{5.3}{GW250929_002732}{4.5}{GW251013_024414}{4.3}{GW251018_152547}{5.6}{GW251021_032215}{4.1}{GW251031_185915}{4.7}{GW251105_125919}{4.7}{GW251108_191328}{4.7}{GW251116_232221}{4.2}{GW251117_213833}{4.1}}[\textcolor{red}{???}]}
\DeclareRobustCommand{\loglikelihoodSURSEVENDQFOURmed}[1]{\IfEqCase{#1}{{GW250205_215215}{34.0}{GW250207_115645}{2367.2}{GW250208_035106}{36.4}{GW250226_224838}{47.1}{GW250227_001245}{46.8}{GW250326_015406}{41.7}{GW250629_121304}{41.9}{GW250701_203440}{148.7}{GW250701_231746}{246.5}{GW250712_142532}{46.7}{GW250717_090104}{26.8}{GW250726_082815}{69.1}{GW250727_180329}{103.8}{GW250727_200148}{68.8}{GW250813_021200}{226.8}{GW250827_012757}{63.0}{GW250830_032709}{57.3}{GW250904_033307}{48.6}{GW250904_102208}{69.6}{GW250912_064008}{58.7}{GW250927_173041}{33.8}{GW250929_002732}{31.2}{GW251013_024414}{52.1}{GW251018_152547}{65.8}{GW251021_032215}{47.0}{GW251031_185915}{73.1}{GW251105_125919}{65.0}{GW251108_191328}{42.2}{GW251116_232221}{153.7}{GW251117_213833}{63.5}}[\textcolor{red}{???}]}
\DeclareRobustCommand{\loglikelihoodSURSEVENDQFOURplus}[1]{\IfEqCase{#1}{{GW250205_215215}{3.1}{GW250207_115645}{5.0}{GW250208_035106}{2.9}{GW250226_224838}{2.5}{GW250227_001245}{2.8}{GW250326_015406}{2.8}{GW250629_121304}{2.5}{GW250701_203440}{2.8}{GW250701_231746}{2.8}{GW250712_142532}{3.2}{GW250717_090104}{2.5}{GW250726_082815}{3.3}{GW250727_180329}{4.3}{GW250727_200148}{2.4}{GW250813_021200}{3.8}{GW250827_012757}{2.8}{GW250830_032709}{2.9}{GW250904_033307}{3.1}{GW250904_102208}{2.7}{GW250912_064008}{2.9}{GW250927_173041}{3.6}{GW250929_002732}{3.0}{GW251013_024414}{2.9}{GW251018_152547}{4.1}{GW251021_032215}{2.5}{GW251031_185915}{3.2}{GW251105_125919}{3.1}{GW251108_191328}{3.2}{GW251116_232221}{2.8}{GW251117_213833}{2.5}}[\textcolor{red}{???}]}
\DeclareRobustCommand{\logpriorSURSEVENDQFOURminus}[1]{\IfEqCase{#1}{{GW250205_215215}{8.5}{GW250207_115645}{9.5}{GW250208_035106}{10.7}{GW250226_224838}{8.5}{GW250227_001245}{10.7}{GW250326_015406}{10.4}{GW250629_121304}{8.6}{GW250701_203440}{6.4}{GW250701_231746}{6.3}{GW250712_142532}{10.8}{GW250717_090104}{8.6}{GW250726_082815}{10.9}{GW250727_180329}{11.0}{GW250727_200148}{10.4}{GW250813_021200}{10.8}{GW250827_012757}{10.8}{GW250830_032709}{8.8}{GW250904_033307}{10.6}{GW250904_102208}{10.8}{GW250912_064008}{8.5}{GW250927_173041}{10.7}{GW250929_002732}{10.5}{GW251013_024414}{10.7}{GW251018_152547}{10.9}{GW251021_032215}{8.7}{GW251031_185915}{10.6}{GW251105_125919}{10.8}{GW251108_191328}{10.5}{GW251116_232221}{8.6}{GW251117_213833}{8.7}}[\textcolor{red}{???}]}
\DeclareRobustCommand{\logpriorSURSEVENDQFOURmed}[1]{\IfEqCase{#1}{{GW250205_215215}{120.0}{GW250207_115645}{102.1}{GW250208_035106}{155.8}{GW250226_224838}{92.5}{GW250227_001245}{132.0}{GW250326_015406}{146.0}{GW250629_121304}{104.1}{GW250701_203440}{57.0}{GW250701_231746}{60.7}{GW250712_142532}{144.6}{GW250717_090104}{105.8}{GW250726_082815}{138.6}{GW250727_180329}{140.7}{GW250727_200148}{139.3}{GW250813_021200}{151.0}{GW250827_012757}{130.2}{GW250830_032709}{88.5}{GW250904_033307}{135.0}{GW250904_102208}{133.9}{GW250912_064008}{89.8}{GW250927_173041}{147.8}{GW250929_002732}{148.0}{GW251013_024414}{142.7}{GW251018_152547}{127.1}{GW251021_032215}{94.3}{GW251031_185915}{135.6}{GW251105_125919}{136.7}{GW251108_191328}{136.5}{GW251116_232221}{107.3}{GW251117_213833}{106.6}}[\textcolor{red}{???}]}
\DeclareRobustCommand{\logpriorSURSEVENDQFOURplus}[1]{\IfEqCase{#1}{{GW250205_215215}{6.8}{GW250207_115645}{7.4}{GW250208_035106}{8.6}{GW250226_224838}{6.7}{GW250227_001245}{8.6}{GW250326_015406}{8.6}{GW250629_121304}{6.8}{GW250701_203440}{4.5}{GW250701_231746}{4.5}{GW250712_142532}{8.5}{GW250717_090104}{6.7}{GW250726_082815}{8.7}{GW250727_180329}{8.9}{GW250727_200148}{8.5}{GW250813_021200}{8.8}{GW250827_012757}{8.6}{GW250830_032709}{6.7}{GW250904_033307}{8.7}{GW250904_102208}{8.6}{GW250912_064008}{6.9}{GW250927_173041}{8.4}{GW250929_002732}{8.6}{GW251013_024414}{8.5}{GW251018_152547}{8.6}{GW251021_032215}{6.8}{GW251031_185915}{8.7}{GW251105_125919}{8.5}{GW251108_191328}{8.6}{GW251116_232221}{6.8}{GW251117_213833}{6.8}}[\textcolor{red}{???}]}
\DeclareRobustCommand{\luminositydistanceSURSEVENDQFOURminus}[1]{\IfEqCase{#1}{{GW250205_215215}{1.2}{GW250207_115645}{0.05}{GW250208_035106}{2.3}{GW250226_224838}{1.7}{GW250227_001245}{0.92}{GW250326_015406}{2.7}{GW250629_121304}{2.7}{GW250701_203440}{0.50}{GW250701_231746}{0.22}{GW250712_142532}{1.4}{GW250717_090104}{2.9}{GW250726_082815}{1.8}{GW250727_180329}{1.07}{GW250727_200148}{0.57}{GW250813_021200}{0.12}{GW250827_012757}{1.2}{GW250830_032709}{2.1}{GW250904_033307}{1.7}{GW250904_102208}{1.00}{GW250912_064008}{1.2}{GW250927_173041}{2.4}{GW250929_002732}{2.0}{GW251013_024414}{1.7}{GW251018_152547}{2.2}{GW251021_032215}{3.0}{GW251031_185915}{1.0}{GW251105_125919}{1.1}{GW251108_191328}{1.5}{GW251116_232221}{0.93}{GW251117_213833}{1.4}}[\textcolor{red}{???}]}
\DeclareRobustCommand{\luminositydistanceSURSEVENDQFOURmed}[1]{\IfEqCase{#1}{{GW250205_215215}{2.6}{GW250207_115645}{0.19}{GW250208_035106}{5.0}{GW250226_224838}{3.4}{GW250227_001245}{2.07}{GW250326_015406}{5.5}{GW250629_121304}{4.9}{GW250701_203440}{1.02}{GW250701_231746}{0.50}{GW250712_142532}{2.5}{GW250717_090104}{5.3}{GW250726_082815}{3.2}{GW250727_180329}{2.37}{GW250727_200148}{1.47}{GW250813_021200}{0.66}{GW250827_012757}{2.8}{GW250830_032709}{3.7}{GW250904_033307}{3.5}{GW250904_102208}{2.58}{GW250912_064008}{2.8}{GW250927_173041}{4.8}{GW250929_002732}{4.2}{GW251013_024414}{3.8}{GW251018_152547}{4.9}{GW251021_032215}{5.6}{GW251031_185915}{2.3}{GW251105_125919}{2.5}{GW251108_191328}{3.3}{GW251116_232221}{2.03}{GW251117_213833}{2.7}}[\textcolor{red}{???}]}
\DeclareRobustCommand{\luminositydistanceSURSEVENDQFOURplus}[1]{\IfEqCase{#1}{{GW250205_215215}{1.8}{GW250207_115645}{0.12}{GW250208_035106}{2.8}{GW250226_224838}{2.1}{GW250227_001245}{1.02}{GW250326_015406}{3.0}{GW250629_121304}{3.7}{GW250701_203440}{0.56}{GW250701_231746}{0.16}{GW250712_142532}{1.5}{GW250717_090104}{3.8}{GW250726_082815}{2.8}{GW250727_180329}{0.60}{GW250727_200148}{0.55}{GW250813_021200}{0.55}{GW250827_012757}{1.4}{GW250830_032709}{3.4}{GW250904_033307}{1.6}{GW250904_102208}{1.21}{GW250912_064008}{1.3}{GW250927_173041}{3.1}{GW250929_002732}{3.1}{GW251013_024414}{2.8}{GW251018_152547}{2.6}{GW251021_032215}{3.9}{GW251031_185915}{2.0}{GW251105_125919}{1.3}{GW251108_191328}{2.2}{GW251116_232221}{0.75}{GW251117_213833}{1.6}}[\textcolor{red}{???}]}
\DeclareRobustCommand{\massonedetSURSEVENDQFOURminus}[1]{\IfEqCase{#1}{{GW250205_215215}{6.6}{GW250207_115645}{1.6}{GW250208_035106}{13}{GW250226_224838}{8.1}{GW250227_001245}{10.0}{GW250326_015406}{12}{GW250629_121304}{25}{GW250701_203440}{6.0}{GW250701_231746}{4.7}{GW250712_142532}{9.3}{GW250717_090104}{12}{GW250726_082815}{12}{GW250727_180329}{12}{GW250727_200148}{7.5}{GW250813_021200}{3.4}{GW250827_012757}{8.3}{GW250830_032709}{18}{GW250904_033307}{6.5}{GW250904_102208}{9.1}{GW250912_064008}{17}{GW250927_173041}{14}{GW250929_002732}{10}{GW251013_024414}{15}{GW251018_152547}{23}{GW251021_032215}{18}{GW251031_185915}{17}{GW251105_125919}{11}{GW251108_191328}{8.8}{GW251116_232221}{4.4}{GW251117_213833}{7.8}}[\textcolor{red}{???}]}
\DeclareRobustCommand{\massonedetSURSEVENDQFOURmed}[1]{\IfEqCase{#1}{{GW250205_215215}{44.4}{GW250207_115645}{36.8}{GW250208_035106}{77}{GW250226_224838}{59.1}{GW250227_001245}{53.4}{GW250326_015406}{68}{GW250629_121304}{123}{GW250701_203440}{45.9}{GW250701_231746}{57.9}{GW250712_142532}{59.0}{GW250717_090104}{76}{GW250726_082815}{83}{GW250727_180329}{52}{GW250727_200148}{55.1}{GW250813_021200}{39.0}{GW250827_012757}{53.6}{GW250830_032709}{107}{GW250904_033307}{45.0}{GW250904_102208}{60.4}{GW250912_064008}{106}{GW250927_173041}{68}{GW250929_002732}{61}{GW251013_024414}{98}{GW251018_152547}{120}{GW251021_032215}{119}{GW251031_185915}{105}{GW251105_125919}{58}{GW251108_191328}{51.6}{GW251116_232221}{45.7}{GW251117_213833}{57.7}}[\textcolor{red}{???}]}
\DeclareRobustCommand{\massonedetSURSEVENDQFOURplus}[1]{\IfEqCase{#1}{{GW250205_215215}{10.3}{GW250207_115645}{1.8}{GW250208_035106}{17}{GW250226_224838}{12.0}{GW250227_001245}{14.4}{GW250326_015406}{16}{GW250629_121304}{42}{GW250701_203440}{5.5}{GW250701_231746}{5.5}{GW250712_142532}{12.2}{GW250717_090104}{19}{GW250726_082815}{17}{GW250727_180329}{19}{GW250727_200148}{11.6}{GW250813_021200}{6.4}{GW250827_012757}{13.5}{GW250830_032709}{17}{GW250904_033307}{10.6}{GW250904_102208}{10.6}{GW250912_064008}{22}{GW250927_173041}{24}{GW250929_002732}{16}{GW251013_024414}{21}{GW251018_152547}{22}{GW251021_032215}{26}{GW251031_185915}{17}{GW251105_125919}{16}{GW251108_191328}{17.1}{GW251116_232221}{6.5}{GW251117_213833}{11.5}}[\textcolor{red}{???}]}
\DeclareRobustCommand{\massonesourceSURSEVENDQFOURminus}[1]{\IfEqCase{#1}{{GW250205_215215}{6.1}{GW250207_115645}{1.7}{GW250208_035106}{9.2}{GW250226_224838}{6.9}{GW250227_001245}{7.8}{GW250326_015406}{7.9}{GW250629_121304}{18}{GW250701_203440}{5.5}{GW250701_231746}{4.5}{GW250712_142532}{8.2}{GW250717_090104}{9.9}{GW250726_082815}{12}{GW250727_180329}{8.0}{GW250727_200148}{5.9}{GW250813_021200}{3.0}{GW250827_012757}{6.5}{GW250830_032709}{17}{GW250904_033307}{5.3}{GW250904_102208}{7.5}{GW250912_064008}{13}{GW250927_173041}{8.9}{GW250929_002732}{8.3}{GW251013_024414}{13}{GW251018_152547}{17}{GW251021_032215}{16}{GW251031_185915}{17}{GW251105_125919}{9.0}{GW251108_191328}{6.8}{GW251116_232221}{4.3}{GW251117_213833}{7.0}}[\textcolor{red}{???}]}
\DeclareRobustCommand{\massonesourceSURSEVENDQFOURmed}[1]{\IfEqCase{#1}{{GW250205_215215}{30.7}{GW250207_115645}{35.2}{GW250208_035106}{43.5}{GW250226_224838}{37.6}{GW250227_001245}{38.9}{GW250326_015406}{37.3}{GW250629_121304}{70}{GW250701_203440}{38.3}{GW250701_231746}{52.7}{GW250712_142532}{41.6}{GW250717_090104}{42.2}{GW250726_082815}{54}{GW250727_180329}{36.9}{GW250727_200148}{43.3}{GW250813_021200}{34.1}{GW250827_012757}{36.4}{GW250830_032709}{67}{GW250904_033307}{28.7}{GW250904_102208}{41.7}{GW250912_064008}{71}{GW250927_173041}{38.9}{GW250929_002732}{36.2}{GW251013_024414}{61}{GW251018_152547}{68}{GW251021_032215}{65}{GW251031_185915}{74}{GW251105_125919}{40.6}{GW251108_191328}{33.4}{GW251116_232221}{33.8}{GW251117_213833}{39.8}}[\textcolor{red}{???}]}
\DeclareRobustCommand{\massonesourceSURSEVENDQFOURplus}[1]{\IfEqCase{#1}{{GW250205_215215}{8.4}{GW250207_115645}{1.6}{GW250208_035106}{13.1}{GW250226_224838}{10.0}{GW250227_001245}{11.2}{GW250326_015406}{11.2}{GW250629_121304}{31}{GW250701_203440}{5.3}{GW250701_231746}{5.2}{GW250712_142532}{10.0}{GW250717_090104}{14.9}{GW250726_082815}{15}{GW250727_180329}{13.1}{GW250727_200148}{8.9}{GW250813_021200}{4.5}{GW250827_012757}{9.7}{GW250830_032709}{18}{GW250904_033307}{7.8}{GW250904_102208}{8.5}{GW250912_064008}{17}{GW250927_173041}{15.6}{GW250929_002732}{13.6}{GW251013_024414}{15}{GW251018_152547}{17}{GW251021_032215}{22}{GW251031_185915}{15}{GW251105_125919}{11.4}{GW251108_191328}{11.7}{GW251116_232221}{5.5}{GW251117_213833}{8.7}}[\textcolor{red}{???}]}
\DeclareRobustCommand{\masstwodetSURSEVENDQFOURminus}[1]{\IfEqCase{#1}{{GW250205_215215}{8.7}{GW250207_115645}{1.5}{GW250208_035106}{20}{GW250226_224838}{11.6}{GW250227_001245}{10.4}{GW250326_015406}{17}{GW250629_121304}{39}{GW250701_203440}{5.4}{GW250701_231746}{1.1}{GW250712_142532}{12}{GW250717_090104}{20}{GW250726_082815}{22}{GW250727_180329}{7.9}{GW250727_200148}{11.0}{GW250813_021200}{6.0}{GW250827_012757}{10.1}{GW250830_032709}{20}{GW250904_033307}{7.6}{GW250904_102208}{12}{GW250912_064008}{28}{GW250927_173041}{17}{GW250929_002732}{15}{GW251013_024414}{22}{GW251018_152547}{24}{GW251021_032215}{31}{GW251031_185915}{19}{GW251105_125919}{12}{GW251108_191328}{11.7}{GW251116_232221}{5.5}{GW251117_213833}{13.2}}[\textcolor{red}{???}]}
\DeclareRobustCommand{\masstwodetSURSEVENDQFOURmed}[1]{\IfEqCase{#1}{{GW250205_215215}{32.7}{GW250207_115645}{31.9}{GW250208_035106}{55}{GW250226_224838}{46.7}{GW250227_001245}{34.9}{GW250326_015406}{51}{GW250629_121304}{83}{GW250701_203440}{31.5}{GW250701_231746}{14.3}{GW250712_142532}{43}{GW250717_090104}{57}{GW250726_082815}{62}{GW250727_180329}{28.2}{GW250727_200148}{43.4}{GW250813_021200}{33.0}{GW250827_012757}{39.7}{GW250830_032709}{47}{GW250904_033307}{33.0}{GW250904_102208}{41}{GW250912_064008}{73}{GW250927_173041}{48}{GW250929_002732}{44}{GW251013_024414}{70}{GW251018_152547}{65}{GW251021_032215}{84}{GW251031_185915}{50}{GW251105_125919}{36}{GW251108_191328}{36.6}{GW251116_232221}{37.5}{GW251117_213833}{44.1}}[\textcolor{red}{???}]}
\DeclareRobustCommand{\masstwodetSURSEVENDQFOURplus}[1]{\IfEqCase{#1}{{GW250205_215215}{6.7}{GW250207_115645}{1.5}{GW250208_035106}{14}{GW250226_224838}{8.6}{GW250227_001245}{9.3}{GW250326_015406}{12}{GW250629_121304}{26}{GW250701_203440}{5.7}{GW250701_231746}{1.2}{GW250712_142532}{10}{GW250717_090104}{13}{GW250726_082815}{14}{GW250727_180329}{9.1}{GW250727_200148}{7.7}{GW250813_021200}{3.2}{GW250827_012757}{7.7}{GW250830_032709}{28}{GW250904_033307}{6.2}{GW250904_102208}{11}{GW250912_064008}{17}{GW250927_173041}{15}{GW250929_002732}{11}{GW251013_024414}{15}{GW251018_152547}{21}{GW251021_032215}{20}{GW251031_185915}{24}{GW251105_125919}{10}{GW251108_191328}{8.4}{GW251116_232221}{4.2}{GW251117_213833}{8.3}}[\textcolor{red}{???}]}
\DeclareRobustCommand{\masstwosourceSURSEVENDQFOURminus}[1]{\IfEqCase{#1}{{GW250205_215215}{6.0}{GW250207_115645}{1.7}{GW250208_035106}{10}{GW250226_224838}{7.5}{GW250227_001245}{7.3}{GW250326_015406}{8.2}{GW250629_121304}{19}{GW250701_203440}{4.7}{GW250701_231746}{1.1}{GW250712_142532}{8.9}{GW250717_090104}{10}{GW250726_082815}{14}{GW250727_180329}{5.3}{GW250727_200148}{8.3}{GW250813_021200}{6.4}{GW250827_012757}{7.0}{GW250830_032709}{11}{GW250904_033307}{5.1}{GW250904_102208}{7.4}{GW250912_064008}{17}{GW250927_173041}{8.5}{GW250929_002732}{7.7}{GW251013_024414}{14}{GW251018_152547}{12}{GW251021_032215}{16}{GW251031_185915}{12}{GW251105_125919}{8.8}{GW251108_191328}{7.5}{GW251116_232221}{4.5}{GW251117_213833}{9.0}}[\textcolor{red}{???}]}
\DeclareRobustCommand{\masstwosourceSURSEVENDQFOURmed}[1]{\IfEqCase{#1}{{GW250205_215215}{22.3}{GW250207_115645}{30.6}{GW250208_035106}{31}{GW250226_224838}{29.5}{GW250227_001245}{25.3}{GW250326_015406}{27.6}{GW250629_121304}{46}{GW250701_203440}{26.2}{GW250701_231746}{13.0}{GW250712_142532}{29.7}{GW250717_090104}{31}{GW250726_082815}{39}{GW250727_180329}{19.6}{GW250727_200148}{34.0}{GW250813_021200}{28.9}{GW250827_012757}{26.7}{GW250830_032709}{29}{GW250904_033307}{20.8}{GW250904_102208}{27.9}{GW250912_064008}{48}{GW250927_173041}{27.2}{GW250929_002732}{25.3}{GW251013_024414}{43}{GW251018_152547}{36}{GW251021_032215}{44}{GW251031_185915}{35}{GW251105_125919}{25.0}{GW251108_191328}{23.4}{GW251116_232221}{27.5}{GW251117_213833}{29.8}}[\textcolor{red}{???}]}
\DeclareRobustCommand{\masstwosourceSURSEVENDQFOURplus}[1]{\IfEqCase{#1}{{GW250205_215215}{5.9}{GW250207_115645}{1.5}{GW250208_035106}{10}{GW250226_224838}{7.7}{GW250227_001245}{7.8}{GW250326_015406}{8.6}{GW250629_121304}{19}{GW250701_203440}{5.4}{GW250701_231746}{1.2}{GW250712_142532}{9.0}{GW250717_090104}{11}{GW250726_082815}{13}{GW250727_180329}{8.7}{GW250727_200148}{6.1}{GW250813_021200}{3.0}{GW250827_012757}{6.6}{GW250830_032709}{18}{GW250904_033307}{5.3}{GW250904_102208}{7.9}{GW250912_064008}{14}{GW250927_173041}{9.1}{GW250929_002732}{8.3}{GW251013_024414}{13}{GW251018_152547}{15}{GW251021_032215}{17}{GW251031_185915}{13}{GW251105_125919}{8.1}{GW251108_191328}{6.7}{GW251116_232221}{4.4}{GW251117_213833}{8.1}}[\textcolor{red}{???}]}
\DeclareRobustCommand{\massratioSURSEVENDQFOURminus}[1]{\IfEqCase{#1}{{GW250205_215215}{0.28}{GW250207_115645}{0.08}{GW250208_035106}{0.32}{GW250226_224838}{0.28}{GW250227_001245}{0.28}{GW250326_015406}{0.31}{GW250629_121304}{0.38}{GW250701_203440}{0.16}{GW250701_231746}{0.04}{GW250712_142532}{0.28}{GW250717_090104}{0.33}{GW250726_082815}{0.34}{GW250727_180329}{0.25}{GW250727_200148}{0.28}{GW250813_021200}{0.24}{GW250827_012757}{0.29}{GW250830_032709}{0.19}{GW250904_033307}{0.27}{GW250904_102208}{0.25}{GW250912_064008}{0.32}{GW250927_173041}{0.33}{GW250929_002732}{0.32}{GW251013_024414}{0.30}{GW251018_152547}{0.23}{GW251021_032215}{0.32}{GW251031_185915}{0.20}{GW251105_125919}{0.30}{GW251108_191328}{0.34}{GW251116_232221}{0.20}{GW251117_213833}{0.30}}[\textcolor{red}{???}]}
\DeclareRobustCommand{\massratioSURSEVENDQFOURmed}[1]{\IfEqCase{#1}{{GW250205_215215}{0.74}{GW250207_115645}{0.87}{GW250208_035106}{0.72}{GW250226_224838}{0.80}{GW250227_001245}{0.66}{GW250326_015406}{0.76}{GW250629_121304}{0.68}{GW250701_203440}{0.68}{GW250701_231746}{0.25}{GW250712_142532}{0.73}{GW250717_090104}{0.76}{GW250726_082815}{0.75}{GW250727_180329}{0.54}{GW250727_200148}{0.80}{GW250813_021200}{0.85}{GW250827_012757}{0.75}{GW250830_032709}{0.44}{GW250904_033307}{0.74}{GW250904_102208}{0.67}{GW250912_064008}{0.69}{GW250927_173041}{0.72}{GW250929_002732}{0.72}{GW251013_024414}{0.72}{GW251018_152547}{0.53}{GW251021_032215}{0.71}{GW251031_185915}{0.47}{GW251105_125919}{0.63}{GW251108_191328}{0.72}{GW251116_232221}{0.82}{GW251117_213833}{0.77}}[\textcolor{red}{???}]}
\DeclareRobustCommand{\massratioSURSEVENDQFOURplus}[1]{\IfEqCase{#1}{{GW250205_215215}{0.23}{GW250207_115645}{0.08}{GW250208_035106}{0.25}{GW250226_224838}{0.18}{GW250227_001245}{0.30}{GW250326_015406}{0.21}{GW250629_121304}{0.28}{GW250701_203440}{0.23}{GW250701_231746}{0.04}{GW250712_142532}{0.24}{GW250717_090104}{0.22}{GW250726_082815}{0.22}{GW250727_180329}{0.38}{GW250727_200148}{0.18}{GW250813_021200}{0.13}{GW250827_012757}{0.23}{GW250830_032709}{0.36}{GW250904_033307}{0.23}{GW250904_102208}{0.29}{GW250912_064008}{0.27}{GW250927_173041}{0.25}{GW250929_002732}{0.25}{GW251013_024414}{0.24}{GW251018_152547}{0.33}{GW251021_032215}{0.26}{GW251031_185915}{0.32}{GW251105_125919}{0.32}{GW251108_191328}{0.25}{GW251116_232221}{0.16}{GW251117_213833}{0.21}}[\textcolor{red}{???}]}
\DeclareRobustCommand{\phaseSURSEVENDQFOURminus}[1]{\IfEqCase{#1}{{GW250205_215215}{2.79}{GW250207_115645}{5.89}{GW250208_035106}{2.55}{GW250226_224838}{2.79}{GW250227_001245}{2.65}{GW250326_015406}{2.86}{GW250629_121304}{2.84}{GW250701_203440}{2.15}{GW250701_231746}{4.83}{GW250712_142532}{2.84}{GW250717_090104}{2.76}{GW250726_082815}{2.70}{GW250727_180329}{3.25}{GW250727_200148}{2.87}{GW250813_021200}{3.31}{GW250827_012757}{2.34}{GW250830_032709}{2.04}{GW250904_033307}{3.03}{GW250904_102208}{2.81}{GW250912_064008}{2.06}{GW250927_173041}{3.01}{GW250929_002732}{2.72}{GW251013_024414}{3.72}{GW251018_152547}{3.79}{GW251021_032215}{2.03}{GW251031_185915}{2.73}{GW251105_125919}{3.26}{GW251108_191328}{2.64}{GW251116_232221}{1.69}{GW251117_213833}{2.73}}[\textcolor{red}{???}]}
\DeclareRobustCommand{\phaseSURSEVENDQFOURmed}[1]{\IfEqCase{#1}{{GW250205_215215}{3.15}{GW250207_115645}{5.93}{GW250208_035106}{2.91}{GW250226_224838}{3.10}{GW250227_001245}{2.95}{GW250326_015406}{3.14}{GW250629_121304}{3.17}{GW250701_203440}{2.38}{GW250701_231746}{5.00}{GW250712_142532}{3.24}{GW250717_090104}{3.12}{GW250726_082815}{3.01}{GW250727_180329}{3.72}{GW250727_200148}{3.14}{GW250813_021200}{3.81}{GW250827_012757}{2.60}{GW250830_032709}{2.26}{GW250904_033307}{3.36}{GW250904_102208}{3.16}{GW250912_064008}{2.34}{GW250927_173041}{3.37}{GW250929_002732}{3.05}{GW251013_024414}{4.03}{GW251018_152547}{4.56}{GW251021_032215}{2.38}{GW251031_185915}{3.14}{GW251105_125919}{3.66}{GW251108_191328}{2.97}{GW251116_232221}{2.00}{GW251117_213833}{3.08}}[\textcolor{red}{???}]}
\DeclareRobustCommand{\phaseSURSEVENDQFOURplus}[1]{\IfEqCase{#1}{{GW250205_215215}{2.80}{GW250207_115645}{0.31}{GW250208_035106}{3.02}{GW250226_224838}{2.85}{GW250227_001245}{3.03}{GW250326_015406}{2.88}{GW250629_121304}{2.78}{GW250701_203440}{3.63}{GW250701_231746}{1.14}{GW250712_142532}{2.64}{GW250717_090104}{2.82}{GW250726_082815}{2.96}{GW250727_180329}{2.15}{GW250727_200148}{2.84}{GW250813_021200}{2.05}{GW250827_012757}{3.39}{GW250830_032709}{3.80}{GW250904_033307}{2.63}{GW250904_102208}{2.80}{GW250912_064008}{3.59}{GW250927_173041}{2.55}{GW250929_002732}{2.93}{GW251013_024414}{2.00}{GW251018_152547}{1.41}{GW251021_032215}{3.50}{GW251031_185915}{2.77}{GW251105_125919}{2.23}{GW251108_191328}{2.99}{GW251116_232221}{3.89}{GW251117_213833}{2.85}}[\textcolor{red}{???}]}
\DeclareRobustCommand{\phioneSURSEVENDQFOURminus}[1]{\IfEqCase{#1}{{GW250205_215215}{2.88}{GW250207_115645}{3.44}{GW250208_035106}{2.86}{GW250226_224838}{2.84}{GW250227_001245}{2.91}{GW250326_015406}{2.83}{GW250629_121304}{2.83}{GW250701_203440}{2.82}{GW250701_231746}{2.73}{GW250712_142532}{2.89}{GW250717_090104}{2.82}{GW250726_082815}{2.85}{GW250727_180329}{3.07}{GW250727_200148}{2.88}{GW250813_021200}{2.51}{GW250827_012757}{2.85}{GW250830_032709}{2.87}{GW250904_033307}{2.91}{GW250904_102208}{2.77}{GW250912_064008}{2.68}{GW250927_173041}{2.83}{GW250929_002732}{2.83}{GW251013_024414}{2.80}{GW251018_152547}{2.31}{GW251021_032215}{2.75}{GW251031_185915}{2.83}{GW251105_125919}{2.84}{GW251108_191328}{2.83}{GW251116_232221}{2.79}{GW251117_213833}{2.87}}[\textcolor{red}{???}]}
\DeclareRobustCommand{\phioneSURSEVENDQFOURmed}[1]{\IfEqCase{#1}{{GW250205_215215}{3.18}{GW250207_115645}{3.64}{GW250208_035106}{3.15}{GW250226_224838}{3.14}{GW250227_001245}{3.22}{GW250326_015406}{3.16}{GW250629_121304}{3.15}{GW250701_203440}{3.14}{GW250701_231746}{3.03}{GW250712_142532}{3.21}{GW250717_090104}{3.13}{GW250726_082815}{3.16}{GW250727_180329}{3.37}{GW250727_200148}{3.20}{GW250813_021200}{2.86}{GW250827_012757}{3.15}{GW250830_032709}{3.18}{GW250904_033307}{3.22}{GW250904_102208}{3.12}{GW250912_064008}{3.10}{GW250927_173041}{3.14}{GW250929_002732}{3.15}{GW251013_024414}{3.11}{GW251018_152547}{2.57}{GW251021_032215}{3.06}{GW251031_185915}{3.14}{GW251105_125919}{3.15}{GW251108_191328}{3.13}{GW251116_232221}{3.11}{GW251117_213833}{3.18}}[\textcolor{red}{???}]}
\DeclareRobustCommand{\phioneSURSEVENDQFOURplus}[1]{\IfEqCase{#1}{{GW250205_215215}{2.80}{GW250207_115645}{2.44}{GW250208_035106}{2.82}{GW250226_224838}{2.83}{GW250227_001245}{2.74}{GW250326_015406}{2.83}{GW250629_121304}{2.81}{GW250701_203440}{2.83}{GW250701_231746}{2.89}{GW250712_142532}{2.76}{GW250717_090104}{2.83}{GW250726_082815}{2.79}{GW250727_180329}{2.64}{GW250727_200148}{2.78}{GW250813_021200}{3.05}{GW250827_012757}{2.83}{GW250830_032709}{2.80}{GW250904_033307}{2.75}{GW250904_102208}{2.83}{GW250912_064008}{2.76}{GW250927_173041}{2.85}{GW250929_002732}{2.80}{GW251013_024414}{2.85}{GW251018_152547}{3.44}{GW251021_032215}{2.90}{GW251031_185915}{2.84}{GW251105_125919}{2.81}{GW251108_191328}{2.85}{GW251116_232221}{2.85}{GW251117_213833}{2.79}}[\textcolor{red}{???}]}
\DeclareRobustCommand{\phionetwoSURSEVENDQFOURminus}[1]{\IfEqCase{#1}{{GW250205_215215}{2.86}{GW250207_115645}{2.22}{GW250208_035106}{2.82}{GW250226_224838}{2.74}{GW250227_001245}{2.73}{GW250326_015406}{2.87}{GW250629_121304}{2.88}{GW250701_203440}{2.88}{GW250701_231746}{2.42}{GW250712_142532}{2.85}{GW250717_090104}{2.78}{GW250726_082815}{2.76}{GW250727_180329}{2.80}{GW250727_200148}{2.79}{GW250813_021200}{2.88}{GW250827_012757}{2.72}{GW250830_032709}{2.56}{GW250904_033307}{2.73}{GW250904_102208}{2.70}{GW250912_064008}{2.77}{GW250927_173041}{2.88}{GW250929_002732}{2.69}{GW251013_024414}{2.76}{GW251018_152547}{2.79}{GW251021_032215}{2.81}{GW251031_185915}{2.81}{GW251105_125919}{2.68}{GW251108_191328}{2.74}{GW251116_232221}{2.65}{GW251117_213833}{2.88}}[\textcolor{red}{???}]}
\DeclareRobustCommand{\phionetwoSURSEVENDQFOURmed}[1]{\IfEqCase{#1}{{GW250205_215215}{3.17}{GW250207_115645}{2.69}{GW250208_035106}{3.10}{GW250226_224838}{3.07}{GW250227_001245}{3.04}{GW250326_015406}{3.19}{GW250629_121304}{3.21}{GW250701_203440}{3.15}{GW250701_231746}{2.66}{GW250712_142532}{3.17}{GW250717_090104}{3.11}{GW250726_082815}{3.07}{GW250727_180329}{3.12}{GW250727_200148}{3.11}{GW250813_021200}{3.23}{GW250827_012757}{3.06}{GW250830_032709}{2.90}{GW250904_033307}{3.06}{GW250904_102208}{3.00}{GW250912_064008}{3.08}{GW250927_173041}{3.19}{GW250929_002732}{2.98}{GW251013_024414}{3.06}{GW251018_152547}{3.06}{GW251021_032215}{3.10}{GW251031_185915}{3.13}{GW251105_125919}{2.99}{GW251108_191328}{3.09}{GW251116_232221}{2.98}{GW251117_213833}{3.19}}[\textcolor{red}{???}]}
\DeclareRobustCommand{\phionetwoSURSEVENDQFOURplus}[1]{\IfEqCase{#1}{{GW250205_215215}{2.79}{GW250207_115645}{3.07}{GW250208_035106}{2.87}{GW250226_224838}{2.91}{GW250227_001245}{2.91}{GW250326_015406}{2.75}{GW250629_121304}{2.75}{GW250701_203440}{2.86}{GW250701_231746}{3.35}{GW250712_142532}{2.78}{GW250717_090104}{2.86}{GW250726_082815}{2.91}{GW250727_180329}{2.82}{GW250727_200148}{2.87}{GW250813_021200}{2.72}{GW250827_012757}{2.87}{GW250830_032709}{3.06}{GW250904_033307}{2.91}{GW250904_102208}{2.97}{GW250912_064008}{2.87}{GW250927_173041}{2.77}{GW250929_002732}{2.97}{GW251013_024414}{2.92}{GW251018_152547}{2.93}{GW251021_032215}{2.88}{GW251031_185915}{2.85}{GW251105_125919}{2.96}{GW251108_191328}{2.84}{GW251116_232221}{2.99}{GW251117_213833}{2.77}}[\textcolor{red}{???}]}
\DeclareRobustCommand{\phitwoSURSEVENDQFOURminus}[1]{\IfEqCase{#1}{{GW250205_215215}{2.90}{GW250207_115645}{2.00}{GW250208_035106}{2.83}{GW250226_224838}{2.80}{GW250227_001245}{2.73}{GW250326_015406}{2.82}{GW250629_121304}{2.81}{GW250701_203440}{2.76}{GW250701_231746}{2.73}{GW250712_142532}{2.87}{GW250717_090104}{2.86}{GW250726_082815}{2.85}{GW250727_180329}{2.75}{GW250727_200148}{2.81}{GW250813_021200}{2.49}{GW250827_012757}{2.73}{GW250830_032709}{2.82}{GW250904_033307}{2.80}{GW250904_102208}{2.84}{GW250912_064008}{2.90}{GW250927_173041}{2.83}{GW250929_002732}{2.86}{GW251013_024414}{2.81}{GW251018_152547}{2.66}{GW251021_032215}{2.82}{GW251031_185915}{2.76}{GW251105_125919}{2.78}{GW251108_191328}{2.80}{GW251116_232221}{2.80}{GW251117_213833}{2.81}}[\textcolor{red}{???}]}
\DeclareRobustCommand{\phitwoSURSEVENDQFOURmed}[1]{\IfEqCase{#1}{{GW250205_215215}{3.22}{GW250207_115645}{2.34}{GW250208_035106}{3.14}{GW250226_224838}{3.12}{GW250227_001245}{3.05}{GW250326_015406}{3.12}{GW250629_121304}{3.13}{GW250701_203440}{3.09}{GW250701_231746}{3.04}{GW250712_142532}{3.19}{GW250717_090104}{3.18}{GW250726_082815}{3.16}{GW250727_180329}{3.08}{GW250727_200148}{3.14}{GW250813_021200}{2.74}{GW250827_012757}{3.04}{GW250830_032709}{3.13}{GW250904_033307}{3.12}{GW250904_102208}{3.15}{GW250912_064008}{3.18}{GW250927_173041}{3.16}{GW250929_002732}{3.17}{GW251013_024414}{3.13}{GW251018_152547}{2.97}{GW251021_032215}{3.13}{GW251031_185915}{3.06}{GW251105_125919}{3.12}{GW251108_191328}{3.12}{GW251116_232221}{3.13}{GW251117_213833}{3.11}}[\textcolor{red}{???}]}
\DeclareRobustCommand{\phitwoSURSEVENDQFOURplus}[1]{\IfEqCase{#1}{{GW250205_215215}{2.76}{GW250207_115645}{3.57}{GW250208_035106}{2.82}{GW250226_224838}{2.86}{GW250227_001245}{2.92}{GW250326_015406}{2.86}{GW250629_121304}{2.83}{GW250701_203440}{2.89}{GW250701_231746}{2.92}{GW250712_142532}{2.75}{GW250717_090104}{2.81}{GW250726_082815}{2.81}{GW250727_180329}{2.89}{GW250727_200148}{2.82}{GW250813_021200}{3.29}{GW250827_012757}{2.95}{GW250830_032709}{2.86}{GW250904_033307}{2.86}{GW250904_102208}{2.81}{GW250912_064008}{2.81}{GW250927_173041}{2.80}{GW250929_002732}{2.78}{GW251013_024414}{2.83}{GW251018_152547}{3.01}{GW251021_032215}{2.82}{GW251031_185915}{2.93}{GW251105_125919}{2.85}{GW251108_191328}{2.84}{GW251116_232221}{2.83}{GW251117_213833}{2.86}}[\textcolor{red}{???}]}
\DeclareRobustCommand{\phijlSURSEVENDQFOURminus}[1]{\IfEqCase{#1}{{GW250205_215215}{2.86}{GW250207_115645}{2.94}{GW250208_035106}{2.90}{GW250226_224838}{2.68}{GW250227_001245}{2.84}{GW250326_015406}{2.80}{GW250629_121304}{2.71}{GW250701_203440}{2.97}{GW250701_231746}{3.09}{GW250712_142532}{3.53}{GW250717_090104}{2.84}{GW250726_082815}{2.54}{GW250727_180329}{3.01}{GW250727_200148}{2.61}{GW250813_021200}{2.16}{GW250827_012757}{2.65}{GW250830_032709}{2.76}{GW250904_033307}{2.83}{GW250904_102208}{2.73}{GW250912_064008}{2.31}{GW250927_173041}{2.82}{GW250929_002732}{2.83}{GW251013_024414}{2.71}{GW251018_152547}{2.62}{GW251021_032215}{2.83}{GW251031_185915}{2.28}{GW251105_125919}{2.96}{GW251108_191328}{2.56}{GW251116_232221}{2.86}{GW251117_213833}{2.92}}[\textcolor{red}{???}]}
\DeclareRobustCommand{\phijlSURSEVENDQFOURmed}[1]{\IfEqCase{#1}{{GW250205_215215}{3.15}{GW250207_115645}{3.43}{GW250208_035106}{3.22}{GW250226_224838}{3.03}{GW250227_001245}{3.25}{GW250326_015406}{3.10}{GW250629_121304}{3.04}{GW250701_203440}{3.33}{GW250701_231746}{3.16}{GW250712_142532}{3.83}{GW250717_090104}{3.16}{GW250726_082815}{2.92}{GW250727_180329}{3.17}{GW250727_200148}{2.92}{GW250813_021200}{2.79}{GW250827_012757}{2.98}{GW250830_032709}{3.08}{GW250904_033307}{3.16}{GW250904_102208}{3.25}{GW250912_064008}{2.59}{GW250927_173041}{3.18}{GW250929_002732}{3.14}{GW251013_024414}{3.04}{GW251018_152547}{3.05}{GW251021_032215}{3.15}{GW251031_185915}{2.58}{GW251105_125919}{3.33}{GW251108_191328}{2.86}{GW251116_232221}{3.14}{GW251117_213833}{3.24}}[\textcolor{red}{???}]}
\DeclareRobustCommand{\phijlSURSEVENDQFOURplus}[1]{\IfEqCase{#1}{{GW250205_215215}{2.83}{GW250207_115645}{2.34}{GW250208_035106}{2.74}{GW250226_224838}{2.91}{GW250227_001245}{2.65}{GW250326_015406}{2.86}{GW250629_121304}{2.89}{GW250701_203440}{2.69}{GW250701_231746}{3.06}{GW250712_142532}{2.18}{GW250717_090104}{2.81}{GW250726_082815}{2.98}{GW250727_180329}{2.94}{GW250727_200148}{3.04}{GW250813_021200}{2.82}{GW250827_012757}{2.93}{GW250830_032709}{2.87}{GW250904_033307}{2.81}{GW250904_102208}{2.54}{GW250912_064008}{3.40}{GW250927_173041}{2.78}{GW250929_002732}{2.82}{GW251013_024414}{2.92}{GW251018_152547}{2.85}{GW251021_032215}{2.82}{GW251031_185915}{3.36}{GW251105_125919}{2.60}{GW251108_191328}{3.11}{GW251116_232221}{2.87}{GW251117_213833}{2.66}}[\textcolor{red}{???}]}
\DeclareRobustCommand{\psiSURSEVENDQFOURminus}[1]{\IfEqCase{#1}{{GW250205_215215}{1.59}{GW250207_115645}{0.16}{GW250208_035106}{1.51}{GW250226_224838}{1.63}{GW250227_001245}{1.50}{GW250326_015406}{1.42}{GW250629_121304}{1.42}{GW250701_203440}{1.37}{GW250701_231746}{1.61}{GW250712_142532}{2.27}{GW250717_090104}{1.41}{GW250726_082815}{1.47}{GW250727_180329}{1.86}{GW250727_200148}{1.06}{GW250813_021200}{0.33}{GW250827_012757}{1.25}{GW250830_032709}{1.46}{GW250904_033307}{1.38}{GW250904_102208}{1.50}{GW250912_064008}{1.42}{GW250927_173041}{1.33}{GW250929_002732}{1.48}{GW251013_024414}{0.84}{GW251018_152547}{1.85}{GW251021_032215}{1.36}{GW251031_185915}{1.42}{GW251105_125919}{1.39}{GW251108_191328}{1.02}{GW251116_232221}{1.11}{GW251117_213833}{1.86}}[\textcolor{red}{???}]}
\DeclareRobustCommand{\psiSURSEVENDQFOURmed}[1]{\IfEqCase{#1}{{GW250205_215215}{1.74}{GW250207_115645}{1.15}{GW250208_035106}{1.68}{GW250226_224838}{1.77}{GW250227_001245}{1.62}{GW250326_015406}{1.63}{GW250629_121304}{1.58}{GW250701_203440}{1.53}{GW250701_231746}{1.74}{GW250712_142532}{2.39}{GW250717_090104}{1.58}{GW250726_082815}{1.66}{GW250727_180329}{1.92}{GW250727_200148}{1.26}{GW250813_021200}{0.93}{GW250827_012757}{1.42}{GW250830_032709}{1.74}{GW250904_033307}{1.59}{GW250904_102208}{1.66}{GW250912_064008}{1.57}{GW250927_173041}{1.51}{GW250929_002732}{1.73}{GW251013_024414}{1.01}{GW251018_152547}{2.07}{GW251021_032215}{1.51}{GW251031_185915}{2.06}{GW251105_125919}{1.73}{GW251108_191328}{1.19}{GW251116_232221}{1.42}{GW251117_213833}{2.05}}[\textcolor{red}{???}]}
\DeclareRobustCommand{\psiSURSEVENDQFOURplus}[1]{\IfEqCase{#1}{{GW250205_215215}{1.28}{GW250207_115645}{0.12}{GW250208_035106}{1.30}{GW250226_224838}{1.23}{GW250227_001245}{1.40}{GW250326_015406}{1.32}{GW250629_121304}{1.40}{GW250701_203440}{1.44}{GW250701_231746}{1.27}{GW250712_142532}{0.66}{GW250717_090104}{1.39}{GW250726_082815}{1.29}{GW250727_180329}{1.15}{GW250727_200148}{1.67}{GW250813_021200}{0.51}{GW250827_012757}{1.54}{GW250830_032709}{1.11}{GW250904_033307}{1.34}{GW250904_102208}{1.30}{GW250912_064008}{1.41}{GW250927_173041}{1.45}{GW250929_002732}{1.18}{GW251013_024414}{1.88}{GW251018_152547}{0.90}{GW251021_032215}{1.48}{GW251031_185915}{0.80}{GW251105_125919}{1.15}{GW251108_191328}{1.76}{GW251116_232221}{1.38}{GW251117_213833}{0.95}}[\textcolor{red}{???}]}
\DeclareRobustCommand{\raSURSEVENDQFOURminus}[1]{\IfEqCase{#1}{{GW250205_215215}{1.63757}{GW250207_115645}{0.04098}{GW250208_035106}{0.35349}{GW250226_224838}{2.52922}{GW250227_001245}{0.09598}{GW250326_015406}{3.59814}{GW250629_121304}{0.63702}{GW250701_203440}{2.77631}{GW250701_231746}{2.94752}{GW250712_142532}{0.11291}{GW250717_090104}{1.88221}{GW250726_082815}{0.72887}{GW250727_180329}{0.19061}{GW250727_200148}{0.04867}{GW250813_021200}{0.06307}{GW250827_012757}{0.37811}{GW250830_032709}{1.55048}{GW250904_033307}{0.54981}{GW250904_102208}{0.10838}{GW250912_064008}{0.08266}{GW250927_173041}{0.46152}{GW250929_002732}{0.53938}{GW251013_024414}{2.33735}{GW251018_152547}{0.42077}{GW251021_032215}{2.29606}{GW251031_185915}{0.18295}{GW251105_125919}{5.90651}{GW251108_191328}{0.12382}{GW251116_232221}{3.56958}{GW251117_213833}{0.44710}}[\textcolor{red}{???}]}
\DeclareRobustCommand{\raSURSEVENDQFOURmed}[1]{\IfEqCase{#1}{{GW250205_215215}{1.87350}{GW250207_115645}{2.83962}{GW250208_035106}{0.96536}{GW250226_224838}{2.93735}{GW250227_001245}{5.05795}{GW250326_015406}{4.99136}{GW250629_121304}{3.59672}{GW250701_203440}{3.18886}{GW250701_231746}{3.14938}{GW250712_142532}{5.07343}{GW250717_090104}{2.26745}{GW250726_082815}{2.38948}{GW250727_180329}{2.39257}{GW250727_200148}{1.69992}{GW250813_021200}{2.37957}{GW250827_012757}{0.74750}{GW250830_032709}{2.13475}{GW250904_033307}{2.29096}{GW250904_102208}{4.10071}{GW250912_064008}{1.65777}{GW250927_173041}{3.31016}{GW250929_002732}{1.46770}{GW251013_024414}{4.87192}{GW251018_152547}{2.31839}{GW251021_032215}{2.75643}{GW251031_185915}{2.78353}{GW251105_125919}{6.01919}{GW251108_191328}{0.38632}{GW251116_232221}{5.25082}{GW251117_213833}{0.97682}}[\textcolor{red}{???}]}
\DeclareRobustCommand{\raSURSEVENDQFOURplus}[1]{\IfEqCase{#1}{{GW250205_215215}{0.27349}{GW250207_115645}{0.04440}{GW250208_035106}{5.07619}{GW250226_224838}{0.40426}{GW250227_001245}{0.08474}{GW250326_015406}{0.91714}{GW250629_121304}{0.96824}{GW250701_203440}{2.86091}{GW250701_231746}{2.94623}{GW250712_142532}{0.48669}{GW250717_090104}{3.76402}{GW250726_082815}{2.81185}{GW250727_180329}{0.38751}{GW250727_200148}{0.04896}{GW250813_021200}{0.10160}{GW250827_012757}{4.43715}{GW250830_032709}{3.44603}{GW250904_033307}{2.93320}{GW250904_102208}{0.17155}{GW250912_064008}{1.37386}{GW250927_173041}{0.87483}{GW250929_002732}{3.97170}{GW251013_024414}{0.27672}{GW251018_152547}{3.47435}{GW251021_032215}{3.24563}{GW251031_185915}{0.15085}{GW251105_125919}{0.17808}{GW251108_191328}{3.92421}{GW251116_232221}{0.69547}{GW251117_213833}{4.40606}}[\textcolor{red}{???}]}
\DeclareRobustCommand{\redshiftSURSEVENDQFOURminus}[1]{\IfEqCase{#1}{{GW250205_215215}{0.19}{GW250207_115645}{0.01}{GW250208_035106}{0.32}{GW250226_224838}{0.25}{GW250227_001245}{0.15}{GW250326_015406}{0.36}{GW250629_121304}{0.37}{GW250701_203440}{0.09}{GW250701_231746}{0.04}{GW250712_142532}{0.22}{GW250717_090104}{0.39}{GW250726_082815}{0.27}{GW250727_180329}{0.17}{GW250727_200148}{0.10}{GW250813_021200}{0.02}{GW250827_012757}{0.19}{GW250830_032709}{0.30}{GW250904_033307}{0.24}{GW250904_102208}{0.15}{GW250912_064008}{0.18}{GW250927_173041}{0.33}{GW250929_002732}{0.29}{GW251013_024414}{0.25}{GW251018_152547}{0.30}{GW251021_032215}{0.40}{GW251031_185915}{0.17}{GW251105_125919}{0.17}{GW251108_191328}{0.23}{GW251116_232221}{0.15}{GW251117_213833}{0.22}}[\textcolor{red}{???}]}
\DeclareRobustCommand{\redshiftSURSEVENDQFOURmed}[1]{\IfEqCase{#1}{{GW250205_215215}{0.45}{GW250207_115645}{0.04}{GW250208_035106}{0.78}{GW250226_224838}{0.57}{GW250227_001245}{0.37}{GW250326_015406}{0.84}{GW250629_121304}{0.77}{GW250701_203440}{0.20}{GW250701_231746}{0.11}{GW250712_142532}{0.44}{GW250717_090104}{0.82}{GW250726_082815}{0.54}{GW250727_180329}{0.42}{GW250727_200148}{0.28}{GW250813_021200}{0.14}{GW250827_012757}{0.48}{GW250830_032709}{0.61}{GW250904_033307}{0.59}{GW250904_102208}{0.45}{GW250912_064008}{0.49}{GW250927_173041}{0.76}{GW250929_002732}{0.68}{GW251013_024414}{0.62}{GW251018_152547}{0.77}{GW251021_032215}{0.85}{GW251031_185915}{0.41}{GW251105_125919}{0.44}{GW251108_191328}{0.55}{GW251116_232221}{0.37}{GW251117_213833}{0.47}}[\textcolor{red}{???}]}
\DeclareRobustCommand{\redshiftSURSEVENDQFOURplus}[1]{\IfEqCase{#1}{{GW250205_215215}{0.25}{GW250207_115645}{0.02}{GW250208_035106}{0.34}{GW250226_224838}{0.27}{GW250227_001245}{0.15}{GW250326_015406}{0.36}{GW250629_121304}{0.44}{GW250701_203440}{0.09}{GW250701_231746}{0.03}{GW250712_142532}{0.22}{GW250717_090104}{0.45}{GW250726_082815}{0.37}{GW250727_180329}{0.09}{GW250727_200148}{0.09}{GW250813_021200}{0.10}{GW250827_012757}{0.19}{GW250830_032709}{0.42}{GW250904_033307}{0.21}{GW250904_102208}{0.17}{GW250912_064008}{0.18}{GW250927_173041}{0.38}{GW250929_002732}{0.39}{GW251013_024414}{0.35}{GW251018_152547}{0.32}{GW251021_032215}{0.46}{GW251031_185915}{0.27}{GW251105_125919}{0.18}{GW251108_191328}{0.29}{GW251116_232221}{0.11}{GW251117_213833}{0.22}}[\textcolor{red}{???}]}
\DeclareRobustCommand{\spinonexSURSEVENDQFOURminus}[1]{\IfEqCase{#1}{{GW250205_215215}{0.56}{GW250207_115645}{0.05}{GW250208_035106}{0.52}{GW250226_224838}{0.54}{GW250227_001245}{0.55}{GW250326_015406}{0.57}{GW250629_121304}{0.59}{GW250701_203440}{0.35}{GW250701_231746}{0.52}{GW250712_142532}{0.55}{GW250717_090104}{0.64}{GW250726_082815}{0.54}{GW250727_180329}{0.71}{GW250727_200148}{0.51}{GW250813_021200}{0.45}{GW250827_012757}{0.50}{GW250830_032709}{0.47}{GW250904_033307}{0.48}{GW250904_102208}{0.55}{GW250912_064008}{0.56}{GW250927_173041}{0.56}{GW250929_002732}{0.58}{GW251013_024414}{0.54}{GW251018_152547}{0.60}{GW251021_032215}{0.56}{GW251031_185915}{0.49}{GW251105_125919}{0.47}{GW251108_191328}{0.51}{GW251116_232221}{0.40}{GW251117_213833}{0.50}}[\textcolor{red}{???}]}
\DeclareRobustCommand{\spinonexSURSEVENDQFOURmed}[1]{\IfEqCase{#1}{{GW250205_215215}{-0.00}{GW250207_115645}{0.01}{GW250208_035106}{0.00}{GW250226_224838}{0.00}{GW250227_001245}{0.00}{GW250326_015406}{-0.00}{GW250629_121304}{-0.00}{GW250701_203440}{-0.00}{GW250701_231746}{0.00}{GW250712_142532}{0.00}{GW250717_090104}{-0.00}{GW250726_082815}{-0.00}{GW250727_180329}{0.04}{GW250727_200148}{0.00}{GW250813_021200}{-0.01}{GW250827_012757}{0.00}{GW250830_032709}{-0.00}{GW250904_033307}{0.00}{GW250904_102208}{-0.01}{GW250912_064008}{-0.06}{GW250927_173041}{0.00}{GW250929_002732}{0.00}{GW251013_024414}{0.00}{GW251018_152547}{0.03}{GW251021_032215}{-0.00}{GW251031_185915}{0.01}{GW251105_125919}{-0.00}{GW251108_191328}{0.00}{GW251116_232221}{0.00}{GW251117_213833}{0.00}}[\textcolor{red}{???}]}
\DeclareRobustCommand{\spinonexSURSEVENDQFOURplus}[1]{\IfEqCase{#1}{{GW250205_215215}{0.54}{GW250207_115645}{0.12}{GW250208_035106}{0.52}{GW250226_224838}{0.53}{GW250227_001245}{0.56}{GW250326_015406}{0.57}{GW250629_121304}{0.58}{GW250701_203440}{0.35}{GW250701_231746}{0.53}{GW250712_142532}{0.54}{GW250717_090104}{0.63}{GW250726_082815}{0.52}{GW250727_180329}{0.66}{GW250727_200148}{0.52}{GW250813_021200}{0.42}{GW250827_012757}{0.53}{GW250830_032709}{0.46}{GW250904_033307}{0.49}{GW250904_102208}{0.54}{GW250912_064008}{0.60}{GW250927_173041}{0.57}{GW250929_002732}{0.58}{GW251013_024414}{0.55}{GW251018_152547}{0.60}{GW251021_032215}{0.55}{GW251031_185915}{0.52}{GW251105_125919}{0.46}{GW251108_191328}{0.52}{GW251116_232221}{0.40}{GW251117_213833}{0.50}}[\textcolor{red}{???}]}
\DeclareRobustCommand{\spinoneySURSEVENDQFOURminus}[1]{\IfEqCase{#1}{{GW250205_215215}{0.55}{GW250207_115645}{0.08}{GW250208_035106}{0.53}{GW250226_224838}{0.53}{GW250227_001245}{0.56}{GW250326_015406}{0.56}{GW250629_121304}{0.58}{GW250701_203440}{0.35}{GW250701_231746}{0.54}{GW250712_142532}{0.54}{GW250717_090104}{0.61}{GW250726_082815}{0.54}{GW250727_180329}{0.71}{GW250727_200148}{0.52}{GW250813_021200}{0.43}{GW250827_012757}{0.52}{GW250830_032709}{0.46}{GW250904_033307}{0.49}{GW250904_102208}{0.52}{GW250912_064008}{0.58}{GW250927_173041}{0.58}{GW250929_002732}{0.60}{GW251013_024414}{0.55}{GW251018_152547}{0.62}{GW251021_032215}{0.56}{GW251031_185915}{0.51}{GW251105_125919}{0.45}{GW251108_191328}{0.51}{GW251116_232221}{0.39}{GW251117_213833}{0.52}}[\textcolor{red}{???}]}
\DeclareRobustCommand{\spinoneySURSEVENDQFOURmed}[1]{\IfEqCase{#1}{{GW250205_215215}{-0.00}{GW250207_115645}{-0.00}{GW250208_035106}{-0.00}{GW250226_224838}{-0.00}{GW250227_001245}{-0.00}{GW250326_015406}{-0.00}{GW250629_121304}{-0.00}{GW250701_203440}{-0.00}{GW250701_231746}{0.03}{GW250712_142532}{-0.00}{GW250717_090104}{0.00}{GW250726_082815}{-0.00}{GW250727_180329}{-0.02}{GW250727_200148}{-0.00}{GW250813_021200}{0.02}{GW250827_012757}{-0.00}{GW250830_032709}{-0.00}{GW250904_033307}{-0.00}{GW250904_102208}{0.00}{GW250912_064008}{0.01}{GW250927_173041}{0.00}{GW250929_002732}{-0.00}{GW251013_024414}{0.00}{GW251018_152547}{0.07}{GW251021_032215}{0.00}{GW251031_185915}{0.00}{GW251105_125919}{-0.00}{GW251108_191328}{0.00}{GW251116_232221}{0.00}{GW251117_213833}{-0.00}}[\textcolor{red}{???}]}
\DeclareRobustCommand{\spinoneySURSEVENDQFOURplus}[1]{\IfEqCase{#1}{{GW250205_215215}{0.54}{GW250207_115645}{0.07}{GW250208_035106}{0.53}{GW250226_224838}{0.53}{GW250227_001245}{0.55}{GW250326_015406}{0.57}{GW250629_121304}{0.58}{GW250701_203440}{0.35}{GW250701_231746}{0.49}{GW250712_142532}{0.54}{GW250717_090104}{0.63}{GW250726_082815}{0.51}{GW250727_180329}{0.67}{GW250727_200148}{0.51}{GW250813_021200}{0.46}{GW250827_012757}{0.52}{GW250830_032709}{0.46}{GW250904_033307}{0.48}{GW250904_102208}{0.55}{GW250912_064008}{0.59}{GW250927_173041}{0.57}{GW250929_002732}{0.58}{GW251013_024414}{0.56}{GW251018_152547}{0.57}{GW251021_032215}{0.55}{GW251031_185915}{0.51}{GW251105_125919}{0.46}{GW251108_191328}{0.52}{GW251116_232221}{0.40}{GW251117_213833}{0.50}}[\textcolor{red}{???}]}
\DeclareRobustCommand{\spinonezSURSEVENDQFOURminus}[1]{\IfEqCase{#1}{{GW250205_215215}{0.51}{GW250207_115645}{0.06}{GW250208_035106}{0.51}{GW250226_224838}{0.36}{GW250227_001245}{0.30}{GW250326_015406}{0.33}{GW250629_121304}{0.54}{GW250701_203440}{0.25}{GW250701_231746}{0.09}{GW250712_142532}{0.32}{GW250717_090104}{0.50}{GW250726_082815}{0.34}{GW250727_180329}{0.31}{GW250727_200148}{0.28}{GW250813_021200}{0.39}{GW250827_012757}{0.47}{GW250830_032709}{0.27}{GW250904_033307}{0.27}{GW250904_102208}{0.30}{GW250912_064008}{0.47}{GW250927_173041}{0.56}{GW250929_002732}{0.44}{GW251013_024414}{0.44}{GW251018_152547}{0.47}{GW251021_032215}{0.39}{GW251031_185915}{0.50}{GW251105_125919}{0.28}{GW251108_191328}{0.36}{GW251116_232221}{0.25}{GW251117_213833}{0.38}}[\textcolor{red}{???}]}
\DeclareRobustCommand{\spinonezSURSEVENDQFOURmed}[1]{\IfEqCase{#1}{{GW250205_215215}{-0.13}{GW250207_115645}{0.00}{GW250208_035106}{-0.04}{GW250226_224838}{0.02}{GW250227_001245}{0.09}{GW250326_015406}{0.13}{GW250629_121304}{-0.09}{GW250701_203440}{0.00}{GW250701_231746}{0.37}{GW250712_142532}{0.07}{GW250717_090104}{-0.03}{GW250726_082815}{0.01}{GW250727_180329}{0.10}{GW250727_200148}{0.05}{GW250813_021200}{-0.19}{GW250827_012757}{-0.10}{GW250830_032709}{0.19}{GW250904_033307}{0.08}{GW250904_102208}{0.05}{GW250912_064008}{0.48}{GW250927_173041}{-0.14}{GW250929_002732}{0.00}{GW251013_024414}{0.01}{GW251018_152547}{0.52}{GW251021_032215}{0.11}{GW251031_185915}{-0.07}{GW251105_125919}{0.01}{GW251108_191328}{0.02}{GW251116_232221}{0.01}{GW251117_213833}{-0.00}}[\textcolor{red}{???}]}
\DeclareRobustCommand{\spinonezSURSEVENDQFOURplus}[1]{\IfEqCase{#1}{{GW250205_215215}{0.34}{GW250207_115645}{0.08}{GW250208_035106}{0.36}{GW250226_224838}{0.43}{GW250227_001245}{0.45}{GW250326_015406}{0.48}{GW250629_121304}{0.38}{GW250701_203440}{0.24}{GW250701_231746}{0.08}{GW250712_142532}{0.46}{GW250717_090104}{0.42}{GW250726_082815}{0.41}{GW250727_180329}{0.28}{GW250727_200148}{0.42}{GW250813_021200}{0.27}{GW250827_012757}{0.29}{GW250830_032709}{0.46}{GW250904_033307}{0.39}{GW250904_102208}{0.41}{GW250912_064008}{0.36}{GW250927_173041}{0.38}{GW250929_002732}{0.43}{GW251013_024414}{0.46}{GW251018_152547}{0.29}{GW251021_032215}{0.51}{GW251031_185915}{0.31}{GW251105_125919}{0.35}{GW251108_191328}{0.41}{GW251116_232221}{0.29}{GW251117_213833}{0.36}}[\textcolor{red}{???}]}
\DeclareRobustCommand{\spintwoxSURSEVENDQFOURminus}[1]{\IfEqCase{#1}{{GW250205_215215}{0.59}{GW250207_115645}{0.09}{GW250208_035106}{0.56}{GW250226_224838}{0.56}{GW250227_001245}{0.56}{GW250326_015406}{0.58}{GW250629_121304}{0.57}{GW250701_203440}{0.57}{GW250701_231746}{0.52}{GW250712_142532}{0.57}{GW250717_090104}{0.58}{GW250726_082815}{0.55}{GW250727_180329}{0.58}{GW250727_200148}{0.54}{GW250813_021200}{0.47}{GW250827_012757}{0.58}{GW250830_032709}{0.56}{GW250904_033307}{0.55}{GW250904_102208}{0.55}{GW250912_064008}{0.56}{GW250927_173041}{0.58}{GW250929_002732}{0.57}{GW251013_024414}{0.58}{GW251018_152547}{0.57}{GW251021_032215}{0.57}{GW251031_185915}{0.58}{GW251105_125919}{0.55}{GW251108_191328}{0.57}{GW251116_232221}{0.46}{GW251117_213833}{0.55}}[\textcolor{red}{???}]}
\DeclareRobustCommand{\spintwoxSURSEVENDQFOURmed}[1]{\IfEqCase{#1}{{GW250205_215215}{0.00}{GW250207_115645}{-0.00}{GW250208_035106}{-0.00}{GW250226_224838}{0.00}{GW250227_001245}{-0.00}{GW250326_015406}{0.00}{GW250629_121304}{0.00}{GW250701_203440}{-0.00}{GW250701_231746}{0.00}{GW250712_142532}{-0.01}{GW250717_090104}{0.00}{GW250726_082815}{0.00}{GW250727_180329}{-0.00}{GW250727_200148}{-0.00}{GW250813_021200}{0.02}{GW250827_012757}{0.00}{GW250830_032709}{0.00}{GW250904_033307}{0.00}{GW250904_102208}{0.00}{GW250912_064008}{0.01}{GW250927_173041}{-0.00}{GW250929_002732}{-0.00}{GW251013_024414}{0.00}{GW251018_152547}{0.01}{GW251021_032215}{-0.00}{GW251031_185915}{0.00}{GW251105_125919}{-0.00}{GW251108_191328}{0.00}{GW251116_232221}{0.00}{GW251117_213833}{0.00}}[\textcolor{red}{???}]}
\DeclareRobustCommand{\spintwoxSURSEVENDQFOURplus}[1]{\IfEqCase{#1}{{GW250205_215215}{0.59}{GW250207_115645}{0.08}{GW250208_035106}{0.57}{GW250226_224838}{0.57}{GW250227_001245}{0.56}{GW250326_015406}{0.57}{GW250629_121304}{0.59}{GW250701_203440}{0.57}{GW250701_231746}{0.53}{GW250712_142532}{0.55}{GW250717_090104}{0.58}{GW250726_082815}{0.57}{GW250727_180329}{0.57}{GW250727_200148}{0.54}{GW250813_021200}{0.56}{GW250827_012757}{0.57}{GW250830_032709}{0.57}{GW250904_033307}{0.54}{GW250904_102208}{0.56}{GW250912_064008}{0.59}{GW250927_173041}{0.59}{GW250929_002732}{0.58}{GW251013_024414}{0.59}{GW251018_152547}{0.59}{GW251021_032215}{0.58}{GW251031_185915}{0.61}{GW251105_125919}{0.58}{GW251108_191328}{0.56}{GW251116_232221}{0.47}{GW251117_213833}{0.55}}[\textcolor{red}{???}]}
\DeclareRobustCommand{\spintwoySURSEVENDQFOURminus}[1]{\IfEqCase{#1}{{GW250205_215215}{0.59}{GW250207_115645}{0.06}{GW250208_035106}{0.56}{GW250226_224838}{0.56}{GW250227_001245}{0.55}{GW250326_015406}{0.57}{GW250629_121304}{0.59}{GW250701_203440}{0.55}{GW250701_231746}{0.51}{GW250712_142532}{0.57}{GW250717_090104}{0.59}{GW250726_082815}{0.56}{GW250727_180329}{0.56}{GW250727_200148}{0.55}{GW250813_021200}{0.46}{GW250827_012757}{0.57}{GW250830_032709}{0.56}{GW250904_033307}{0.56}{GW250904_102208}{0.57}{GW250912_064008}{0.57}{GW250927_173041}{0.58}{GW250929_002732}{0.59}{GW251013_024414}{0.58}{GW251018_152547}{0.55}{GW251021_032215}{0.57}{GW251031_185915}{0.57}{GW251105_125919}{0.56}{GW251108_191328}{0.56}{GW251116_232221}{0.47}{GW251117_213833}{0.53}}[\textcolor{red}{???}]}
\DeclareRobustCommand{\spintwoySURSEVENDQFOURmed}[1]{\IfEqCase{#1}{{GW250205_215215}{-0.00}{GW250207_115645}{0.01}{GW250208_035106}{-0.00}{GW250226_224838}{0.00}{GW250227_001245}{0.00}{GW250326_015406}{0.00}{GW250629_121304}{0.00}{GW250701_203440}{0.00}{GW250701_231746}{0.00}{GW250712_142532}{-0.00}{GW250717_090104}{-0.00}{GW250726_082815}{-0.00}{GW250727_180329}{0.00}{GW250727_200148}{0.00}{GW250813_021200}{0.02}{GW250827_012757}{0.01}{GW250830_032709}{0.00}{GW250904_033307}{0.00}{GW250904_102208}{-0.00}{GW250912_064008}{-0.00}{GW250927_173041}{-0.00}{GW250929_002732}{-0.00}{GW251013_024414}{0.00}{GW251018_152547}{0.01}{GW251021_032215}{0.00}{GW251031_185915}{0.00}{GW251105_125919}{0.00}{GW251108_191328}{0.00}{GW251116_232221}{0.00}{GW251117_213833}{0.00}}[\textcolor{red}{???}]}
\DeclareRobustCommand{\spintwoySURSEVENDQFOURplus}[1]{\IfEqCase{#1}{{GW250205_215215}{0.58}{GW250207_115645}{0.15}{GW250208_035106}{0.57}{GW250226_224838}{0.56}{GW250227_001245}{0.56}{GW250326_015406}{0.57}{GW250629_121304}{0.58}{GW250701_203440}{0.57}{GW250701_231746}{0.53}{GW250712_142532}{0.55}{GW250717_090104}{0.59}{GW250726_082815}{0.56}{GW250727_180329}{0.58}{GW250727_200148}{0.54}{GW250813_021200}{0.53}{GW250827_012757}{0.57}{GW250830_032709}{0.56}{GW250904_033307}{0.55}{GW250904_102208}{0.57}{GW250912_064008}{0.54}{GW250927_173041}{0.59}{GW250929_002732}{0.57}{GW251013_024414}{0.60}{GW251018_152547}{0.59}{GW251021_032215}{0.57}{GW251031_185915}{0.60}{GW251105_125919}{0.56}{GW251108_191328}{0.57}{GW251116_232221}{0.48}{GW251117_213833}{0.53}}[\textcolor{red}{???}]}
\DeclareRobustCommand{\spintwozSURSEVENDQFOURminus}[1]{\IfEqCase{#1}{{GW250205_215215}{0.59}{GW250207_115645}{0.07}{GW250208_035106}{0.56}{GW250226_224838}{0.50}{GW250227_001245}{0.45}{GW250326_015406}{0.45}{GW250629_121304}{0.58}{GW250701_203440}{0.38}{GW250701_231746}{0.44}{GW250712_142532}{0.43}{GW250717_090104}{0.56}{GW250726_082815}{0.49}{GW250727_180329}{0.43}{GW250727_200148}{0.42}{GW250813_021200}{0.44}{GW250827_012757}{0.56}{GW250830_032709}{0.48}{GW250904_033307}{0.40}{GW250904_102208}{0.46}{GW250912_064008}{0.46}{GW250927_173041}{0.60}{GW250929_002732}{0.59}{GW251013_024414}{0.58}{GW251018_152547}{0.49}{GW251021_032215}{0.50}{GW251031_185915}{0.52}{GW251105_125919}{0.47}{GW251108_191328}{0.47}{GW251116_232221}{0.42}{GW251117_213833}{0.47}}[\textcolor{red}{???}]}
\DeclareRobustCommand{\spintwozSURSEVENDQFOURmed}[1]{\IfEqCase{#1}{{GW250205_215215}{-0.09}{GW250207_115645}{0.00}{GW250208_035106}{-0.02}{GW250226_224838}{-0.00}{GW250227_001245}{0.05}{GW250326_015406}{0.07}{GW250629_121304}{-0.02}{GW250701_203440}{0.01}{GW250701_231746}{0.01}{GW250712_142532}{0.07}{GW250717_090104}{-0.02}{GW250726_082815}{0.01}{GW250727_180329}{0.05}{GW250727_200148}{0.03}{GW250813_021200}{-0.12}{GW250827_012757}{-0.07}{GW250830_032709}{0.04}{GW250904_033307}{0.06}{GW250904_102208}{0.03}{GW250912_064008}{0.18}{GW250927_173041}{-0.09}{GW250929_002732}{-0.06}{GW251013_024414}{-0.02}{GW251018_152547}{0.06}{GW251021_032215}{0.05}{GW251031_185915}{0.01}{GW251105_125919}{0.01}{GW251108_191328}{0.03}{GW251116_232221}{-0.02}{GW251117_213833}{-0.00}}[\textcolor{red}{???}]}
\DeclareRobustCommand{\spintwozSURSEVENDQFOURplus}[1]{\IfEqCase{#1}{{GW250205_215215}{0.44}{GW250207_115645}{0.09}{GW250208_035106}{0.46}{GW250226_224838}{0.45}{GW250227_001245}{0.55}{GW250326_015406}{0.56}{GW250629_121304}{0.51}{GW250701_203440}{0.42}{GW250701_231746}{0.48}{GW250712_142532}{0.56}{GW250717_090104}{0.48}{GW250726_082815}{0.49}{GW250727_180329}{0.57}{GW250727_200148}{0.48}{GW250813_021200}{0.31}{GW250827_012757}{0.42}{GW250830_032709}{0.59}{GW250904_033307}{0.55}{GW250904_102208}{0.50}{GW250912_064008}{0.60}{GW250927_173041}{0.47}{GW250929_002732}{0.44}{GW251013_024414}{0.50}{GW251018_152547}{0.61}{GW251021_032215}{0.59}{GW251031_185915}{0.56}{GW251105_125919}{0.49}{GW251108_191328}{0.57}{GW251116_232221}{0.30}{GW251117_213833}{0.44}}[\textcolor{red}{???}]}
\DeclareRobustCommand{\symmetricmassratioSURSEVENDQFOURminus}[1]{\IfEqCase{#1}{{GW250205_215215}{0.03}{GW250207_115645}{0.00}{GW250208_035106}{0.04}{GW250226_224838}{0.02}{GW250227_001245}{0.04}{GW250326_015406}{0.03}{GW250629_121304}{0.06}{GW250701_203440}{0.02}{GW250701_231746}{0.02}{GW250712_142532}{0.03}{GW250717_090104}{0.04}{GW250726_082815}{0.04}{GW250727_180329}{0.05}{GW250727_200148}{0.02}{GW250813_021200}{0.01}{GW250827_012757}{0.03}{GW250830_032709}{0.05}{GW250904_033307}{0.03}{GW250904_102208}{0.03}{GW250912_064008}{0.04}{GW250927_173041}{0.04}{GW250929_002732}{0.04}{GW251013_024414}{0.03}{GW251018_152547}{0.05}{GW251021_032215}{0.04}{GW251031_185915}{0.05}{GW251105_125919}{0.05}{GW251108_191328}{0.04}{GW251116_232221}{0.01}{GW251117_213833}{0.03}}[\textcolor{red}{???}]}
\DeclareRobustCommand{\symmetricmassratioSURSEVENDQFOURmed}[1]{\IfEqCase{#1}{{GW250205_215215}{0.24}{GW250207_115645}{0.25}{GW250208_035106}{0.24}{GW250226_224838}{0.25}{GW250227_001245}{0.24}{GW250326_015406}{0.25}{GW250629_121304}{0.24}{GW250701_203440}{0.24}{GW250701_231746}{0.16}{GW250712_142532}{0.24}{GW250717_090104}{0.25}{GW250726_082815}{0.25}{GW250727_180329}{0.23}{GW250727_200148}{0.25}{GW250813_021200}{0.25}{GW250827_012757}{0.24}{GW250830_032709}{0.21}{GW250904_033307}{0.24}{GW250904_102208}{0.24}{GW250912_064008}{0.24}{GW250927_173041}{0.24}{GW250929_002732}{0.24}{GW251013_024414}{0.24}{GW251018_152547}{0.23}{GW251021_032215}{0.24}{GW251031_185915}{0.22}{GW251105_125919}{0.24}{GW251108_191328}{0.24}{GW251116_232221}{0.25}{GW251117_213833}{0.25}}[\textcolor{red}{???}]}
\DeclareRobustCommand{\symmetricmassratioSURSEVENDQFOURplus}[1]{\IfEqCase{#1}{{GW250205_215215}{0.01}{GW250207_115645}{0.00}{GW250208_035106}{0.01}{GW250226_224838}{0.00}{GW250227_001245}{0.01}{GW250326_015406}{0.00}{GW250629_121304}{0.01}{GW250701_203440}{0.01}{GW250701_231746}{0.02}{GW250712_142532}{0.01}{GW250717_090104}{0.00}{GW250726_082815}{0.00}{GW250727_180329}{0.02}{GW250727_200148}{0.00}{GW250813_021200}{0.00}{GW250827_012757}{0.01}{GW250830_032709}{0.03}{GW250904_033307}{0.01}{GW250904_102208}{0.01}{GW250912_064008}{0.01}{GW250927_173041}{0.01}{GW250929_002732}{0.01}{GW251013_024414}{0.01}{GW251018_152547}{0.02}{GW251021_032215}{0.01}{GW251031_185915}{0.03}{GW251105_125919}{0.01}{GW251108_191328}{0.01}{GW251116_232221}{0.00}{GW251117_213833}{0.00}}[\textcolor{red}{???}]}
\DeclareRobustCommand{\thetajnSURSEVENDQFOURminus}[1]{\IfEqCase{#1}{{GW250205_215215}{1.27}{GW250207_115645}{0.36}{GW250208_035106}{1.01}{GW250226_224838}{1.96}{GW250227_001245}{0.64}{GW250326_015406}{1.39}{GW250629_121304}{1.66}{GW250701_203440}{1.58}{GW250701_231746}{0.34}{GW250712_142532}{1.10}{GW250717_090104}{1.04}{GW250726_082815}{1.93}{GW250727_180329}{2.12}{GW250727_200148}{0.54}{GW250813_021200}{1.03}{GW250827_012757}{1.81}{GW250830_032709}{1.22}{GW250904_033307}{0.74}{GW250904_102208}{0.46}{GW250912_064008}{2.21}{GW250927_173041}{1.21}{GW250929_002732}{1.19}{GW251013_024414}{1.25}{GW251018_152547}{1.78}{GW251021_032215}{1.83}{GW251031_185915}{1.49}{GW251105_125919}{1.02}{GW251108_191328}{0.57}{GW251116_232221}{0.93}{GW251117_213833}{1.15}}[\textcolor{red}{???}]}
\DeclareRobustCommand{\thetajnSURSEVENDQFOURmed}[1]{\IfEqCase{#1}{{GW250205_215215}{1.60}{GW250207_115645}{1.18}{GW250208_035106}{1.25}{GW250226_224838}{2.25}{GW250227_001245}{0.85}{GW250326_015406}{1.64}{GW250629_121304}{1.96}{GW250701_203440}{1.97}{GW250701_231746}{1.09}{GW250712_142532}{2.33}{GW250717_090104}{1.28}{GW250726_082815}{2.22}{GW250727_180329}{2.44}{GW250727_200148}{2.60}{GW250813_021200}{1.44}{GW250827_012757}{2.12}{GW250830_032709}{1.61}{GW250904_033307}{0.95}{GW250904_102208}{0.65}{GW250912_064008}{2.54}{GW250927_173041}{1.50}{GW250929_002732}{1.53}{GW251013_024414}{1.71}{GW251018_152547}{2.24}{GW251021_032215}{2.07}{GW251031_185915}{2.02}{GW251105_125919}{1.31}{GW251108_191328}{0.76}{GW251116_232221}{1.18}{GW251117_213833}{1.40}}[\textcolor{red}{???}]}
\DeclareRobustCommand{\thetajnSURSEVENDQFOURplus}[1]{\IfEqCase{#1}{{GW250205_215215}{1.22}{GW250207_115645}{0.14}{GW250208_035106}{1.63}{GW250226_224838}{0.68}{GW250227_001245}{1.97}{GW250326_015406}{1.26}{GW250629_121304}{0.93}{GW250701_203440}{0.79}{GW250701_231746}{1.29}{GW250712_142532}{0.62}{GW250717_090104}{1.61}{GW250726_082815}{0.71}{GW250727_180329}{0.51}{GW250727_200148}{0.40}{GW250813_021200}{0.60}{GW250827_012757}{0.78}{GW250830_032709}{1.16}{GW250904_033307}{1.91}{GW250904_102208}{1.98}{GW250912_064008}{0.44}{GW250927_173041}{1.33}{GW250929_002732}{1.30}{GW251013_024414}{1.04}{GW251018_152547}{0.55}{GW251021_032215}{0.85}{GW251031_185915}{0.70}{GW251105_125919}{1.49}{GW251108_191328}{1.93}{GW251116_232221}{1.70}{GW251117_213833}{1.49}}[\textcolor{red}{???}]}
\DeclareRobustCommand{\tiltoneSURSEVENDQFOURminus}[1]{\IfEqCase{#1}{{GW250205_215215}{1.16}{GW250207_115645}{0.98}{GW250208_035106}{1.16}{GW250226_224838}{0.97}{GW250227_001245}{0.83}{GW250326_015406}{0.83}{GW250629_121304}{1.14}{GW250701_203440}{0.99}{GW250701_231746}{0.24}{GW250712_142532}{0.91}{GW250717_090104}{1.06}{GW250726_082815}{0.98}{GW250727_180329}{0.64}{GW250727_200148}{0.90}{GW250813_021200}{1.14}{GW250827_012757}{1.13}{GW250830_032709}{0.71}{GW250904_033307}{0.87}{GW250904_102208}{0.90}{GW250912_064008}{0.53}{GW250927_173041}{1.21}{GW250929_002732}{1.02}{GW251013_024414}{1.03}{GW251018_152547}{0.49}{GW251021_032215}{0.85}{GW251031_185915}{1.11}{GW251105_125919}{0.99}{GW251108_191328}{0.98}{GW251116_232221}{1.00}{GW251117_213833}{1.05}}[\textcolor{red}{???}]}
\DeclareRobustCommand{\tiltoneSURSEVENDQFOURmed}[1]{\IfEqCase{#1}{{GW250205_215215}{1.98}{GW250207_115645}{1.39}{GW250208_035106}{1.75}{GW250226_224838}{1.46}{GW250227_001245}{1.25}{GW250326_015406}{1.20}{GW250629_121304}{1.88}{GW250701_203440}{1.56}{GW250701_231746}{0.91}{GW250712_142532}{1.31}{GW250717_090104}{1.67}{GW250726_082815}{1.48}{GW250727_180329}{1.38}{GW250727_200148}{1.33}{GW250813_021200}{2.16}{GW250827_012757}{1.94}{GW250830_032709}{0.99}{GW250904_033307}{1.25}{GW250904_102208}{1.36}{GW250912_064008}{0.76}{GW250927_173041}{1.98}{GW250929_002732}{1.56}{GW251013_024414}{1.53}{GW251018_152547}{0.76}{GW251021_032215}{1.22}{GW251031_185915}{1.85}{GW251105_125919}{1.49}{GW251108_191328}{1.45}{GW251116_232221}{1.47}{GW251117_213833}{1.60}}[\textcolor{red}{???}]}
\DeclareRobustCommand{\tiltoneSURSEVENDQFOURplus}[1]{\IfEqCase{#1}{{GW250205_215215}{0.81}{GW250207_115645}{1.16}{GW250208_035106}{0.97}{GW250226_224838}{1.07}{GW250227_001245}{1.08}{GW250326_015406}{1.09}{GW250629_121304}{0.89}{GW250701_203440}{1.02}{GW250701_231746}{0.20}{GW250712_142532}{1.11}{GW250717_090104}{0.97}{GW250726_082815}{1.07}{GW250727_180329}{0.77}{GW250727_200148}{1.11}{GW250813_021200}{0.68}{GW250827_012757}{0.85}{GW250830_032709}{1.08}{GW250904_033307}{1.10}{GW250904_102208}{1.05}{GW250912_064008}{0.76}{GW250927_173041}{0.84}{GW250929_002732}{1.07}{GW251013_024414}{1.07}{GW251018_152547}{0.62}{GW251021_032215}{1.19}{GW251031_185915}{0.90}{GW251105_125919}{1.06}{GW251108_191328}{1.10}{GW251116_232221}{1.07}{GW251117_213833}{1.02}}[\textcolor{red}{???}]}
\DeclareRobustCommand{\tilttwoSURSEVENDQFOURminus}[1]{\IfEqCase{#1}{{GW250205_215215}{1.18}{GW250207_115645}{0.97}{GW250208_035106}{1.14}{GW250226_224838}{1.08}{GW250227_001245}{0.97}{GW250326_015406}{0.93}{GW250629_121304}{1.15}{GW250701_203440}{0.95}{GW250701_231746}{1.04}{GW250712_142532}{0.92}{GW250717_090104}{1.13}{GW250726_082815}{1.05}{GW250727_180329}{0.97}{GW250727_200148}{0.97}{GW250813_021200}{1.16}{GW250827_012757}{1.18}{GW250830_032709}{1.00}{GW250904_033307}{0.93}{GW250904_102208}{0.99}{GW250912_064008}{0.80}{GW250927_173041}{1.23}{GW250929_002732}{1.17}{GW251013_024414}{1.12}{GW251018_152547}{0.95}{GW251021_032215}{0.99}{GW251031_185915}{1.06}{GW251105_125919}{1.04}{GW251108_191328}{1.01}{GW251116_232221}{1.08}{GW251117_213833}{1.07}}[\textcolor{red}{???}]}
\DeclareRobustCommand{\tilttwoSURSEVENDQFOURmed}[1]{\IfEqCase{#1}{{GW250205_215215}{1.86}{GW250207_115645}{1.41}{GW250208_035106}{1.69}{GW250226_224838}{1.60}{GW250227_001245}{1.36}{GW250326_015406}{1.31}{GW250629_121304}{1.68}{GW250701_203440}{1.52}{GW250701_231746}{1.51}{GW250712_142532}{1.29}{GW250717_090104}{1.66}{GW250726_082815}{1.53}{GW250727_180329}{1.39}{GW250727_200148}{1.43}{GW250813_021200}{1.96}{GW250827_012757}{1.84}{GW250830_032709}{1.38}{GW250904_033307}{1.32}{GW250904_102208}{1.43}{GW250912_064008}{1.09}{GW250927_173041}{1.87}{GW250929_002732}{1.80}{GW251013_024414}{1.66}{GW251018_152547}{1.33}{GW251021_032215}{1.38}{GW251031_185915}{1.53}{GW251105_125919}{1.51}{GW251108_191328}{1.42}{GW251116_232221}{1.69}{GW251117_213833}{1.59}}[\textcolor{red}{???}]}
\DeclareRobustCommand{\tilttwoSURSEVENDQFOURplus}[1]{\IfEqCase{#1}{{GW250205_215215}{0.90}{GW250207_115645}{1.16}{GW250208_035106}{1.03}{GW250226_224838}{1.07}{GW250227_001245}{1.18}{GW250326_015406}{1.21}{GW250629_121304}{1.03}{GW250701_203440}{1.05}{GW250701_231746}{1.10}{GW250712_142532}{1.20}{GW250717_090104}{1.04}{GW250726_082815}{1.10}{GW250727_180329}{1.15}{GW250727_200148}{1.14}{GW250813_021200}{0.79}{GW250827_012757}{0.93}{GW250830_032709}{1.19}{GW250904_033307}{1.20}{GW250904_102208}{1.16}{GW250912_064008}{1.27}{GW250927_173041}{0.94}{GW250929_002732}{0.96}{GW251013_024414}{1.05}{GW251018_152547}{1.20}{GW251021_032215}{1.21}{GW251031_185915}{1.10}{GW251105_125919}{1.11}{GW251108_191328}{1.15}{GW251116_232221}{0.99}{GW251117_213833}{1.05}}[\textcolor{red}{???}]}
\DeclareRobustCommand{\totalmassdetSURSEVENDQFOURminus}[1]{\IfEqCase{#1}{{GW250205_215215}{7.8}{GW250207_115645}{0.62}{GW250208_035106}{19}{GW250226_224838}{11}{GW250227_001245}{8.2}{GW250326_015406}{19}{GW250629_121304}{33}{GW250701_203440}{4.0}{GW250701_231746}{3.6}{GW250712_142532}{11}{GW250717_090104}{16}{GW250726_082815}{17}{GW250727_180329}{6.5}{GW250727_200148}{9.2}{GW250813_021200}{3.8}{GW250827_012757}{9.0}{GW250830_032709}{22}{GW250904_033307}{5.4}{GW250904_102208}{8.8}{GW250912_064008}{20}{GW250927_173041}{18}{GW250929_002732}{13}{GW251013_024414}{16}{GW251018_152547}{24}{GW251021_032215}{23}{GW251031_185915}{21}{GW251105_125919}{7.3}{GW251108_191328}{9.2}{GW251116_232221}{4.3}{GW251117_213833}{9.2}}[\textcolor{red}{???}]}
\DeclareRobustCommand{\totalmassdetSURSEVENDQFOURmed}[1]{\IfEqCase{#1}{{GW250205_215215}{77.3}{GW250207_115645}{68.71}{GW250208_035106}{132}{GW250226_224838}{106}{GW250227_001245}{88.4}{GW250326_015406}{120}{GW250629_121304}{205}{GW250701_203440}{77.2}{GW250701_231746}{72.2}{GW250712_142532}{101}{GW250717_090104}{132}{GW250726_082815}{144}{GW250727_180329}{80.6}{GW250727_200148}{98.2}{GW250813_021200}{72.1}{GW250827_012757}{93.8}{GW250830_032709}{156}{GW250904_033307}{78.2}{GW250904_102208}{101.0}{GW250912_064008}{178}{GW250927_173041}{117}{GW250929_002732}{104}{GW251013_024414}{167}{GW251018_152547}{185}{GW251021_032215}{203}{GW251031_185915}{155}{GW251105_125919}{94.3}{GW251108_191328}{88.6}{GW251116_232221}{83.3}{GW251117_213833}{101.3}}[\textcolor{red}{???}]}
\DeclareRobustCommand{\totalmassdetSURSEVENDQFOURplus}[1]{\IfEqCase{#1}{{GW250205_215215}{8.4}{GW250207_115645}{0.68}{GW250208_035106}{18}{GW250226_224838}{13}{GW250227_001245}{11.1}{GW250326_015406}{17}{GW250629_121304}{46}{GW250701_203440}{4.3}{GW250701_231746}{4.4}{GW250712_142532}{12}{GW250717_090104}{20}{GW250726_082815}{17}{GW250727_180329}{12.0}{GW250727_200148}{11.9}{GW250813_021200}{3.4}{GW250827_012757}{9.3}{GW250830_032709}{25}{GW250904_033307}{7.0}{GW250904_102208}{10.9}{GW250912_064008}{17}{GW250927_173041}{26}{GW250929_002732}{17}{GW251013_024414}{19}{GW251018_152547}{18}{GW251021_032215}{23}{GW251031_185915}{22}{GW251105_125919}{10.0}{GW251108_191328}{11.9}{GW251116_232221}{4.6}{GW251117_213833}{10.6}}[\textcolor{red}{???}]}
\DeclareRobustCommand{\totalmasssourceSURSEVENDQFOURminus}[1]{\IfEqCase{#1}{{GW250205_215215}{7.8}{GW250207_115645}{1.54}{GW250208_035106}{11}{GW250226_224838}{10.0}{GW250227_001245}{7.4}{GW250326_015406}{10}{GW250629_121304}{23}{GW250701_203440}{5.2}{GW250701_231746}{3.9}{GW250712_142532}{9.4}{GW250717_090104}{14}{GW250726_082815}{17}{GW250727_180329}{5.7}{GW250727_200148}{6.8}{GW250813_021200}{4.8}{GW250827_012757}{7.5}{GW250830_032709}{16}{GW250904_033307}{5.8}{GW250904_102208}{6.8}{GW250912_064008}{14}{GW250927_173041}{11}{GW250929_002732}{11}{GW251013_024414}{18}{GW251018_152547}{17}{GW251021_032215}{20}{GW251031_185915}{14}{GW251105_125919}{8.2}{GW251108_191328}{8.6}{GW251116_232221}{5.0}{GW251117_213833}{8.8}}[\textcolor{red}{???}]}
\DeclareRobustCommand{\totalmasssourceSURSEVENDQFOURmed}[1]{\IfEqCase{#1}{{GW250205_215215}{53.2}{GW250207_115645}{65.96}{GW250208_035106}{74}{GW250226_224838}{67.0}{GW250227_001245}{64.4}{GW250326_015406}{65}{GW250629_121304}{116}{GW250701_203440}{64.3}{GW250701_231746}{65.7}{GW250712_142532}{70.6}{GW250717_090104}{73}{GW250726_082815}{93}{GW250727_180329}{57.7}{GW250727_200148}{77.0}{GW250813_021200}{63.0}{GW250827_012757}{63.2}{GW250830_032709}{95}{GW250904_033307}{49.5}{GW250904_102208}{69.5}{GW250912_064008}{119}{GW250927_173041}{66}{GW250929_002732}{62}{GW251013_024414}{104}{GW251018_152547}{104}{GW251021_032215}{109}{GW251031_185915}{109}{GW251105_125919}{65.7}{GW251108_191328}{57.4}{GW251116_232221}{61.0}{GW251117_213833}{69.0}}[\textcolor{red}{???}]}
\DeclareRobustCommand{\totalmasssourceSURSEVENDQFOURplus}[1]{\IfEqCase{#1}{{GW250205_215215}{9.2}{GW250207_115645}{0.95}{GW250208_035106}{17}{GW250226_224838}{14.0}{GW250227_001245}{10.0}{GW250326_015406}{16}{GW250629_121304}{35}{GW250701_203440}{6.3}{GW250701_231746}{4.6}{GW250712_142532}{14.1}{GW250717_090104}{20}{GW250726_082815}{20}{GW250727_180329}{8.1}{GW250727_200148}{8.9}{GW250813_021200}{3.3}{GW250827_012757}{10.2}{GW250830_032709}{26}{GW250904_033307}{8.9}{GW250904_102208}{9.1}{GW250912_064008}{17}{GW250927_173041}{17}{GW250929_002732}{15}{GW251013_024414}{19}{GW251018_152547}{22}{GW251021_032215}{31}{GW251031_185915}{15}{GW251105_125919}{9.6}{GW251108_191328}{10.2}{GW251116_232221}{7.5}{GW251117_213833}{12.6}}[\textcolor{red}{???}]}
\DeclareRobustCommand{\finalmassdetSURSEVENDQFOURminus}[1]{\IfEqCase{#1}{{GW250205_215215}{7.0}{GW250207_115645}{0.55}{GW250208_035106}{17}{GW250226_224838}{9.7}{GW250227_001245}{7.4}{GW250326_015406}{17}{GW250629_121304}{30}{GW250701_203440}{3.5}{GW250701_231746}{3.7}{GW250712_142532}{9.7}{GW250717_090104}{15}{GW250726_082815}{15}{GW250727_180329}{6.3}{GW250727_200148}{8.3}{GW250813_021200}{3.5}{GW250827_012757}{8.3}{GW250830_032709}{19}{GW250904_033307}{4.9}{GW250904_102208}{7.8}{GW250912_064008}{16}{GW250927_173041}{17}{GW250929_002732}{12}{GW251013_024414}{14}{GW251018_152547}{20}{GW251021_032215}{20}{GW251031_185915}{19}{GW251105_125919}{6.8}{GW251108_191328}{8.4}{GW251116_232221}{3.9}{GW251117_213833}{8.3}}[\textcolor{red}{???}]}
\DeclareRobustCommand{\finalmassdetSURSEVENDQFOURmed}[1]{\IfEqCase{#1}{{GW250205_215215}{74.0}{GW250207_115645}{65.40}{GW250208_035106}{126}{GW250226_224838}{100.5}{GW250227_001245}{84.1}{GW250326_015406}{114}{GW250629_121304}{196}{GW250701_203440}{73.7}{GW250701_231746}{70.1}{GW250712_142532}{96.5}{GW250717_090104}{126}{GW250726_082815}{137}{GW250727_180329}{76.9}{GW250727_200148}{93.4}{GW250813_021200}{69.0}{GW250827_012757}{89.7}{GW250830_032709}{149}{GW250904_033307}{74.3}{GW250904_102208}{96.3}{GW250912_064008}{167}{GW250927_173041}{112}{GW250929_002732}{100}{GW251013_024414}{160}{GW251018_152547}{175}{GW251021_032215}{193}{GW251031_185915}{150}{GW251105_125919}{90.2}{GW251108_191328}{84.5}{GW251116_232221}{79.3}{GW251117_213833}{96.7}}[\textcolor{red}{???}]}
\DeclareRobustCommand{\finalmassdetSURSEVENDQFOURplus}[1]{\IfEqCase{#1}{{GW250205_215215}{7.6}{GW250207_115645}{0.62}{GW250208_035106}{16}{GW250226_224838}{11.5}{GW250227_001245}{10.2}{GW250326_015406}{15}{GW250629_121304}{44}{GW250701_203440}{3.8}{GW250701_231746}{4.6}{GW250712_142532}{10.8}{GW250717_090104}{19}{GW250726_082815}{16}{GW250727_180329}{12.5}{GW250727_200148}{10.6}{GW250813_021200}{3.1}{GW250827_012757}{8.7}{GW250830_032709}{22}{GW250904_033307}{6.3}{GW250904_102208}{9.5}{GW250912_064008}{15}{GW250927_173041}{25}{GW250929_002732}{16}{GW251013_024414}{17}{GW251018_152547}{15}{GW251021_032215}{20}{GW251031_185915}{19}{GW251105_125919}{9.5}{GW251108_191328}{11.0}{GW251116_232221}{4.1}{GW251117_213833}{9.4}}[\textcolor{red}{???}]}
\DeclareRobustCommand{\finalspinSURSEVENDQFOURminus}[1]{\IfEqCase{#1}{{GW250205_215215}{0.13}{GW250207_115645}{0.01}{GW250208_035106}{0.15}{GW250226_224838}{0.09}{GW250227_001245}{0.12}{GW250326_015406}{0.10}{GW250629_121304}{0.19}{GW250701_203440}{0.07}{GW250701_231746}{0.05}{GW250712_142532}{0.11}{GW250717_090104}{0.13}{GW250726_082815}{0.12}{GW250727_180329}{0.09}{GW250727_200148}{0.08}{GW250813_021200}{0.07}{GW250827_012757}{0.11}{GW250830_032709}{0.21}{GW250904_033307}{0.08}{GW250904_102208}{0.11}{GW250912_064008}{0.11}{GW250927_173041}{0.15}{GW250929_002732}{0.13}{GW251013_024414}{0.11}{GW251018_152547}{0.16}{GW251021_032215}{0.13}{GW251031_185915}{0.20}{GW251105_125919}{0.15}{GW251108_191328}{0.12}{GW251116_232221}{0.05}{GW251117_213833}{0.11}}[\textcolor{red}{???}]}
\DeclareRobustCommand{\finalspinSURSEVENDQFOURmed}[1]{\IfEqCase{#1}{{GW250205_215215}{0.64}{GW250207_115645}{0.69}{GW250208_035106}{0.66}{GW250226_224838}{0.69}{GW250227_001245}{0.71}{GW250326_015406}{0.73}{GW250629_121304}{0.64}{GW250701_203440}{0.68}{GW250701_231746}{0.73}{GW250712_142532}{0.71}{GW250717_090104}{0.67}{GW250726_082815}{0.69}{GW250727_180329}{0.71}{GW250727_200148}{0.71}{GW250813_021200}{0.63}{GW250827_012757}{0.64}{GW250830_032709}{0.70}{GW250904_033307}{0.71}{GW250904_102208}{0.70}{GW250912_064008}{0.81}{GW250927_173041}{0.63}{GW250929_002732}{0.68}{GW251013_024414}{0.68}{GW251018_152547}{0.82}{GW251021_032215}{0.72}{GW251031_185915}{0.61}{GW251105_125919}{0.67}{GW251108_191328}{0.69}{GW251116_232221}{0.69}{GW251117_213833}{0.68}}[\textcolor{red}{???}]}
\DeclareRobustCommand{\finalspinSURSEVENDQFOURplus}[1]{\IfEqCase{#1}{{GW250205_215215}{0.09}{GW250207_115645}{0.01}{GW250208_035106}{0.10}{GW250226_224838}{0.08}{GW250227_001245}{0.10}{GW250326_015406}{0.08}{GW250629_121304}{0.11}{GW250701_203440}{0.06}{GW250701_231746}{0.04}{GW250712_142532}{0.08}{GW250717_090104}{0.10}{GW250726_082815}{0.08}{GW250727_180329}{0.08}{GW250727_200148}{0.07}{GW250813_021200}{0.04}{GW250827_012757}{0.08}{GW250830_032709}{0.13}{GW250904_033307}{0.07}{GW250904_102208}{0.09}{GW250912_064008}{0.06}{GW250927_173041}{0.11}{GW250929_002732}{0.10}{GW251013_024414}{0.12}{GW251018_152547}{0.07}{GW251021_032215}{0.11}{GW251031_185915}{0.13}{GW251105_125919}{0.09}{GW251108_191328}{0.09}{GW251116_232221}{0.05}{GW251117_213833}{0.08}}[\textcolor{red}{???}]}
\DeclareRobustCommand{\finalmasssourceSURSEVENDQFOURminus}[1]{\IfEqCase{#1}{{GW250205_215215}{7.4}{GW250207_115645}{1.44}{GW250208_035106}{11}{GW250226_224838}{9.5}{GW250227_001245}{7.0}{GW250326_015406}{9.8}{GW250629_121304}{22}{GW250701_203440}{4.9}{GW250701_231746}{3.9}{GW250712_142532}{8.8}{GW250717_090104}{13}{GW250726_082815}{17}{GW250727_180329}{5.6}{GW250727_200148}{6.2}{GW250813_021200}{4.4}{GW250827_012757}{7.2}{GW250830_032709}{16}{GW250904_033307}{5.6}{GW250904_102208}{6.5}{GW250912_064008}{13}{GW250927_173041}{11}{GW250929_002732}{10}{GW251013_024414}{17}{GW251018_152547}{16}{GW251021_032215}{19}{GW251031_185915}{14}{GW251105_125919}{8.1}{GW251108_191328}{8.2}{GW251116_232221}{4.7}{GW251117_213833}{8.3}}[\textcolor{red}{???}]}
\DeclareRobustCommand{\finalmasssourceSURSEVENDQFOURmed}[1]{\IfEqCase{#1}{{GW250205_215215}{50.9}{GW250207_115645}{62.78}{GW250208_035106}{70}{GW250226_224838}{63.8}{GW250227_001245}{61.4}{GW250326_015406}{61.4}{GW250629_121304}{111}{GW250701_203440}{61.4}{GW250701_231746}{63.7}{GW250712_142532}{67.1}{GW250717_090104}{70}{GW250726_082815}{89}{GW250727_180329}{55.1}{GW250727_200148}{73.2}{GW250813_021200}{60.2}{GW250827_012757}{60.5}{GW250830_032709}{92}{GW250904_033307}{47.0}{GW250904_102208}{66.3}{GW250912_064008}{112}{GW250927_173041}{64}{GW250929_002732}{59}{GW251013_024414}{99}{GW251018_152547}{98}{GW251021_032215}{103}{GW251031_185915}{105}{GW251105_125919}{62.9}{GW251108_191328}{54.7}{GW251116_232221}{58.1}{GW251117_213833}{65.8}}[\textcolor{red}{???}]}
\DeclareRobustCommand{\finalmasssourceSURSEVENDQFOURplus}[1]{\IfEqCase{#1}{{GW250205_215215}{8.7}{GW250207_115645}{0.88}{GW250208_035106}{16}{GW250226_224838}{13.1}{GW250227_001245}{9.1}{GW250326_015406}{14.8}{GW250629_121304}{34}{GW250701_203440}{5.9}{GW250701_231746}{4.7}{GW250712_142532}{13.1}{GW250717_090104}{19}{GW250726_082815}{19}{GW250727_180329}{8.0}{GW250727_200148}{8.3}{GW250813_021200}{3.0}{GW250827_012757}{9.6}{GW250830_032709}{24}{GW250904_033307}{8.4}{GW250904_102208}{8.4}{GW250912_064008}{16}{GW250927_173041}{17}{GW250929_002732}{14}{GW251013_024414}{18}{GW251018_152547}{20}{GW251021_032215}{29}{GW251031_185915}{14}{GW251105_125919}{9.0}{GW251108_191328}{9.8}{GW251116_232221}{7.1}{GW251117_213833}{11.8}}[\textcolor{red}{???}]}
\DeclareRobustCommand{\radiatedenergySURSEVENDQFOURminus}[1]{\IfEqCase{#1}{{GW250205_215215}{0.6}{GW250207_115645}{0.1}{GW250208_035106}{1.1}{GW250226_224838}{0.8}{GW250227_001245}{0.9}{GW250326_015406}{1.0}{GW250629_121304}{2.0}{GW250701_203440}{0.5}{GW250701_231746}{0.2}{GW250712_142532}{1.1}{GW250717_090104}{1.0}{GW250726_082815}{1.4}{GW250727_180329}{0.6}{GW250727_200148}{0.9}{GW250813_021200}{0.5}{GW250827_012757}{0.7}{GW250830_032709}{1.9}{GW250904_033307}{0.5}{GW250904_102208}{0.9}{GW250912_064008}{2.5}{GW250927_173041}{0.9}{GW250929_002732}{0.9}{GW251013_024414}{1.5}{GW251018_152547}{2.4}{GW251021_032215}{1.8}{GW251031_185915}{1.6}{GW251105_125919}{1.0}{GW251108_191328}{0.8}{GW251116_232221}{0.4}{GW251117_213833}{0.9}}[\textcolor{red}{???}]}
\DeclareRobustCommand{\radiatedenergySURSEVENDQFOURmed}[1]{\IfEqCase{#1}{{GW250205_215215}{2.3}{GW250207_115645}{3.2}{GW250208_035106}{3.2}{GW250226_224838}{3.2}{GW250227_001245}{3.1}{GW250326_015406}{3.3}{GW250629_121304}{4.8}{GW250701_203440}{2.9}{GW250701_231746}{2.0}{GW250712_142532}{3.5}{GW250717_090104}{3.3}{GW250726_082815}{4.3}{GW250727_180329}{2.5}{GW250727_200148}{3.8}{GW250813_021200}{2.7}{GW250827_012757}{2.7}{GW250830_032709}{3.9}{GW250904_033307}{2.4}{GW250904_102208}{3.3}{GW250912_064008}{7.1}{GW250927_173041}{2.7}{GW250929_002732}{2.8}{GW251013_024414}{4.7}{GW251018_152547}{5.8}{GW251021_032215}{5.3}{GW251031_185915}{4.0}{GW251105_125919}{2.9}{GW251108_191328}{2.7}{GW251116_232221}{2.9}{GW251117_213833}{3.2}}[\textcolor{red}{???}]}
\DeclareRobustCommand{\radiatedenergySURSEVENDQFOURplus}[1]{\IfEqCase{#1}{{GW250205_215215}{0.7}{GW250207_115645}{0.1}{GW250208_035106}{1.2}{GW250226_224838}{1.1}{GW250227_001245}{1.1}{GW250326_015406}{1.2}{GW250629_121304}{2.3}{GW250701_203440}{0.6}{GW250701_231746}{0.2}{GW250712_142532}{1.2}{GW250717_090104}{1.3}{GW250726_082815}{1.6}{GW250727_180329}{0.8}{GW250727_200148}{1.0}{GW250813_021200}{0.4}{GW250827_012757}{0.8}{GW250830_032709}{2.8}{GW250904_033307}{0.7}{GW250904_102208}{1.0}{GW250912_064008}{2.2}{GW250927_173041}{1.1}{GW250929_002732}{1.1}{GW251013_024414}{1.7}{GW251018_152547}{2.3}{GW251021_032215}{2.3}{GW251031_185915}{1.7}{GW251105_125919}{1.0}{GW251108_191328}{0.9}{GW251116_232221}{0.5}{GW251117_213833}{1.0}}[\textcolor{red}{???}]}
\DeclareRobustCommand{\networkoptimalsnrSURSEVENDQFOURminus}[1]{\IfEqCase{#1}{{GW250205_215215}{1.8}{GW250207_115645}{1.7}{GW250208_035106}{1.7}{GW250226_224838}{1.7}{GW250227_001245}{1.8}{GW250326_015406}{1.7}{GW250629_121304}{1.7}{GW250701_203440}{1.7}{GW250701_231746}{1.6}{GW250712_142532}{1.7}{GW250717_090104}{1.7}{GW250726_082815}{1.7}{GW250727_180329}{1.7}{GW250727_200148}{1.7}{GW250813_021200}{1.7}{GW250827_012757}{1.7}{GW250830_032709}{1.7}{GW250904_033307}{1.7}{GW250904_102208}{1.7}{GW250912_064008}{1.7}{GW250927_173041}{1.8}{GW250929_002732}{1.8}{GW251013_024414}{1.7}{GW251018_152547}{1.7}{GW251021_032215}{1.7}{GW251031_185915}{1.7}{GW251105_125919}{1.7}{GW251108_191328}{1.7}{GW251116_232221}{1.7}{GW251117_213833}{1.7}}[\textcolor{red}{???}]}
\DeclareRobustCommand{\networkoptimalsnrSURSEVENDQFOURmed}[1]{\IfEqCase{#1}{{GW250205_215215}{8.2}{GW250207_115645}{68.9}{GW250208_035106}{8.5}{GW250226_224838}{9.7}{GW250227_001245}{9.7}{GW250326_015406}{9.1}{GW250629_121304}{9.2}{GW250701_203440}{17.4}{GW250701_231746}{22.4}{GW250712_142532}{9.7}{GW250717_090104}{7.3}{GW250726_082815}{11.7}{GW250727_180329}{14.4}{GW250727_200148}{11.8}{GW250813_021200}{21.4}{GW250827_012757}{11.2}{GW250830_032709}{10.7}{GW250904_033307}{9.9}{GW250904_102208}{11.8}{GW250912_064008}{10.8}{GW250927_173041}{8.2}{GW250929_002732}{7.9}{GW251013_024414}{10.2}{GW251018_152547}{11.5}{GW251021_032215}{9.7}{GW251031_185915}{12.1}{GW251105_125919}{11.4}{GW251108_191328}{9.2}{GW251116_232221}{17.6}{GW251117_213833}{11.3}}[\textcolor{red}{???}]}
\DeclareRobustCommand{\networkoptimalsnrSURSEVENDQFOURplus}[1]{\IfEqCase{#1}{{GW250205_215215}{1.7}{GW250207_115645}{1.7}{GW250208_035106}{1.7}{GW250226_224838}{1.7}{GW250227_001245}{1.7}{GW250326_015406}{1.7}{GW250629_121304}{1.7}{GW250701_203440}{1.7}{GW250701_231746}{1.6}{GW250712_142532}{1.7}{GW250717_090104}{1.7}{GW250726_082815}{1.7}{GW250727_180329}{1.7}{GW250727_200148}{1.7}{GW250813_021200}{1.7}{GW250827_012757}{1.7}{GW250830_032709}{1.7}{GW250904_033307}{1.7}{GW250904_102208}{1.7}{GW250912_064008}{1.7}{GW250927_173041}{1.7}{GW250929_002732}{1.7}{GW251013_024414}{1.7}{GW251018_152547}{1.7}{GW251021_032215}{1.7}{GW251031_185915}{1.7}{GW251105_125919}{1.7}{GW251108_191328}{1.7}{GW251116_232221}{1.7}{GW251117_213833}{1.7}}[\textcolor{red}{???}]}
\DeclareRobustCommand{\networkmatchedfiltersnrSURSEVENDQFOURminus}[1]{\IfEqCase{#1}{{GW250205_215215}{0.6}{GW250207_115645}{0.1}{GW250208_035106}{0.5}{GW250226_224838}{0.4}{GW250227_001245}{0.5}{GW250326_015406}{0.5}{GW250629_121304}{0.5}{GW250701_203440}{0.2}{GW250701_231746}{0.2}{GW250712_142532}{0.5}{GW250717_090104}{0.6}{GW250726_082815}{0.5}{GW250727_180329}{0.4}{GW250727_200148}{0.3}{GW250813_021200}{0.3}{GW250827_012757}{0.4}{GW250830_032709}{0.4}{GW250904_033307}{0.5}{GW250904_102208}{0.4}{GW250912_064008}{0.4}{GW250927_173041}{0.7}{GW250929_002732}{0.6}{GW251013_024414}{0.4}{GW251018_152547}{0.5}{GW251021_032215}{0.4}{GW251031_185915}{0.4}{GW251105_125919}{0.4}{GW251108_191328}{0.5}{GW251116_232221}{0.2}{GW251117_213833}{0.4}}[\textcolor{red}{???}]}
\DeclareRobustCommand{\networkmatchedfiltersnrSURSEVENDQFOURmed}[1]{\IfEqCase{#1}{{GW250205_215215}{8.6}{GW250207_115645}{68.9}{GW250208_035106}{8.8}{GW250226_224838}{10.0}{GW250227_001245}{10.0}{GW250326_015406}{9.4}{GW250629_121304}{9.4}{GW250701_203440}{17.6}{GW250701_231746}{22.5}{GW250712_142532}{10.0}{GW250717_090104}{7.6}{GW250726_082815}{12.0}{GW250727_180329}{14.7}{GW250727_200148}{12.1}{GW250813_021200}{21.6}{GW250827_012757}{11.5}{GW250830_032709}{11.0}{GW250904_033307}{10.2}{GW250904_102208}{12.1}{GW250912_064008}{11.1}{GW250927_173041}{8.5}{GW250929_002732}{8.2}{GW251013_024414}{10.5}{GW251018_152547}{11.7}{GW251021_032215}{10.0}{GW251031_185915}{12.4}{GW251105_125919}{11.7}{GW251108_191328}{9.5}{GW251116_232221}{17.8}{GW251117_213833}{11.5}}[\textcolor{red}{???}]}
\DeclareRobustCommand{\networkmatchedfiltersnrSURSEVENDQFOURplus}[1]{\IfEqCase{#1}{{GW250205_215215}{0.4}{GW250207_115645}{0.1}{GW250208_035106}{0.3}{GW250226_224838}{0.3}{GW250227_001245}{0.3}{GW250326_015406}{0.3}{GW250629_121304}{0.3}{GW250701_203440}{0.2}{GW250701_231746}{0.1}{GW250712_142532}{0.4}{GW250717_090104}{0.3}{GW250726_082815}{0.3}{GW250727_180329}{0.3}{GW250727_200148}{0.2}{GW250813_021200}{0.2}{GW250827_012757}{0.3}{GW250830_032709}{0.3}{GW250904_033307}{0.3}{GW250904_102208}{0.2}{GW250912_064008}{0.2}{GW250927_173041}{0.4}{GW250929_002732}{0.4}{GW251013_024414}{0.3}{GW251018_152547}{0.3}{GW251021_032215}{0.3}{GW251031_185915}{0.3}{GW251105_125919}{0.3}{GW251108_191328}{0.3}{GW251116_232221}{0.2}{GW251117_213833}{0.2}}[\textcolor{red}{???}]}
\DeclareRobustCommand{\costhetajnSURSEVENDQFOURminus}[1]{\IfEqCase{#1}{{GW250205_215215}{0.92}{GW250207_115645}{0.14}{GW250208_035106}{1.29}{GW250226_224838}{0.35}{GW250227_001245}{1.61}{GW250326_015406}{0.90}{GW250629_121304}{0.59}{GW250701_203440}{0.54}{GW250701_231746}{1.19}{GW250712_142532}{0.29}{GW250717_090104}{1.25}{GW250726_082815}{0.37}{GW250727_180329}{0.22}{GW250727_200148}{0.13}{GW250813_021200}{0.58}{GW250827_012757}{0.45}{GW250830_032709}{0.89}{GW250904_033307}{1.54}{GW250904_102208}{1.67}{GW250912_064008}{0.16}{GW250927_173041}{1.02}{GW250929_002732}{1.00}{GW251013_024414}{0.78}{GW251018_152547}{0.32}{GW251021_032215}{0.49}{GW251031_185915}{0.48}{GW251105_125919}{1.20}{GW251108_191328}{1.63}{GW251116_232221}{1.34}{GW251117_213833}{1.14}}[\textcolor{red}{???}]}
\DeclareRobustCommand{\costhetajnSURSEVENDQFOURmed}[1]{\IfEqCase{#1}{{GW250205_215215}{-0.02}{GW250207_115645}{0.38}{GW250208_035106}{0.32}{GW250226_224838}{-0.63}{GW250227_001245}{0.66}{GW250326_015406}{-0.07}{GW250629_121304}{-0.38}{GW250701_203440}{-0.39}{GW250701_231746}{0.46}{GW250712_142532}{-0.69}{GW250717_090104}{0.28}{GW250726_082815}{-0.60}{GW250727_180329}{-0.77}{GW250727_200148}{-0.86}{GW250813_021200}{0.13}{GW250827_012757}{-0.52}{GW250830_032709}{-0.04}{GW250904_033307}{0.58}{GW250904_102208}{0.79}{GW250912_064008}{-0.83}{GW250927_173041}{0.07}{GW250929_002732}{0.05}{GW251013_024414}{-0.14}{GW251018_152547}{-0.62}{GW251021_032215}{-0.48}{GW251031_185915}{-0.43}{GW251105_125919}{0.25}{GW251108_191328}{0.73}{GW251116_232221}{0.38}{GW251117_213833}{0.17}}[\textcolor{red}{???}]}
\DeclareRobustCommand{\costhetajnSURSEVENDQFOURplus}[1]{\IfEqCase{#1}{{GW250205_215215}{0.97}{GW250207_115645}{0.30}{GW250208_035106}{0.65}{GW250226_224838}{1.59}{GW250227_001245}{0.32}{GW250326_015406}{1.04}{GW250629_121304}{1.34}{GW250701_203440}{1.32}{GW250701_231746}{0.27}{GW250712_142532}{1.02}{GW250717_090104}{0.69}{GW250726_082815}{1.56}{GW250727_180329}{1.72}{GW250727_200148}{0.38}{GW250813_021200}{0.79}{GW250827_012757}{1.47}{GW250830_032709}{0.96}{GW250904_033307}{0.40}{GW250904_102208}{0.19}{GW250912_064008}{1.77}{GW250927_173041}{0.89}{GW250929_002732}{0.90}{GW251013_024414}{1.04}{GW251018_152547}{1.51}{GW251021_032215}{1.45}{GW251031_185915}{1.30}{GW251105_125919}{0.70}{GW251108_191328}{0.26}{GW251116_232221}{0.59}{GW251117_213833}{0.80}}[\textcolor{red}{???}]}
\DeclareRobustCommand{\cosiotaSURSEVENDQFOURminus}[1]{\IfEqCase{#1}{{GW250205_215215}{0.93}{GW250207_115645}{0.14}{GW250208_035106}{1.18}{GW250226_224838}{0.38}{GW250227_001245}{1.55}{GW250326_015406}{0.91}{GW250629_121304}{0.69}{GW250701_203440}{0.51}{GW250701_231746}{1.10}{GW250712_142532}{0.29}{GW250717_090104}{1.13}{GW250726_082815}{0.43}{GW250727_180329}{0.27}{GW250727_200148}{0.15}{GW250813_021200}{0.69}{GW250827_012757}{0.51}{GW250830_032709}{0.90}{GW250904_033307}{1.52}{GW250904_102208}{1.63}{GW250912_064008}{0.21}{GW250927_173041}{0.98}{GW250929_002732}{1.00}{GW251013_024414}{0.80}{GW251018_152547}{0.35}{GW251021_032215}{0.52}{GW251031_185915}{0.59}{GW251105_125919}{1.14}{GW251108_191328}{1.63}{GW251116_232221}{1.35}{GW251117_213833}{1.09}}[\textcolor{red}{???}]}
\DeclareRobustCommand{\cosiotaSURSEVENDQFOURmed}[1]{\IfEqCase{#1}{{GW250205_215215}{-0.02}{GW250207_115645}{0.38}{GW250208_035106}{0.22}{GW250226_224838}{-0.60}{GW250227_001245}{0.61}{GW250326_015406}{-0.06}{GW250629_121304}{-0.27}{GW250701_203440}{-0.43}{GW250701_231746}{0.40}{GW250712_142532}{-0.69}{GW250717_090104}{0.18}{GW250726_082815}{-0.54}{GW250727_180329}{-0.69}{GW250727_200148}{-0.84}{GW250813_021200}{0.19}{GW250827_012757}{-0.46}{GW250830_032709}{-0.02}{GW250904_033307}{0.56}{GW250904_102208}{0.77}{GW250912_064008}{-0.77}{GW250927_173041}{0.04}{GW250929_002732}{0.06}{GW251013_024414}{-0.13}{GW251018_152547}{-0.57}{GW251021_032215}{-0.46}{GW251031_185915}{-0.30}{GW251105_125919}{0.20}{GW251108_191328}{0.73}{GW251116_232221}{0.39}{GW251117_213833}{0.14}}[\textcolor{red}{???}]}
\DeclareRobustCommand{\cosiotaSURSEVENDQFOURplus}[1]{\IfEqCase{#1}{{GW250205_215215}{0.96}{GW250207_115645}{0.30}{GW250208_035106}{0.74}{GW250226_224838}{1.55}{GW250227_001245}{0.36}{GW250326_015406}{1.03}{GW250629_121304}{1.22}{GW250701_203440}{1.37}{GW250701_231746}{0.29}{GW250712_142532}{1.02}{GW250717_090104}{0.79}{GW250726_082815}{1.50}{GW250727_180329}{1.60}{GW250727_200148}{0.40}{GW250813_021200}{0.73}{GW250827_012757}{1.41}{GW250830_032709}{0.94}{GW250904_033307}{0.41}{GW250904_102208}{0.21}{GW250912_064008}{1.69}{GW250927_173041}{0.91}{GW250929_002732}{0.89}{GW251013_024414}{1.03}{GW251018_152547}{1.45}{GW251021_032215}{1.42}{GW251031_185915}{1.14}{GW251105_125919}{0.76}{GW251108_191328}{0.26}{GW251116_232221}{0.58}{GW251117_213833}{0.82}}[\textcolor{red}{???}]}
\DeclareRobustCommand{\tiltoneinfinitySURSEVENDQFOURminus}[1]{\IfEqCase{#1}{{GW250205_215215}{1.15}{GW250207_115645}{1.00}{GW250208_035106}{1.16}{GW250226_224838}{0.98}{GW250227_001245}{0.83}{GW250326_015406}{0.83}{GW250629_121304}{1.16}{GW250701_203440}{0.99}{GW250701_231746}{0.24}{GW250712_142532}{0.90}{GW250726_082815}{0.97}{GW250727_180329}{0.64}{GW250727_200148}{0.90}{GW250813_021200}{1.15}{GW250827_012757}{1.14}{GW250904_033307}{0.86}{GW250904_102208}{0.92}{GW251031_185915}{1.11}{GW251105_125919}{0.98}{GW251108_191328}{0.98}{GW251116_232221}{0.98}{GW251117_213833}{1.04}}[\textcolor{red}{???}]}
\DeclareRobustCommand{\tiltoneinfinitySURSEVENDQFOURmed}[1]{\IfEqCase{#1}{{GW250205_215215}{1.98}{GW250207_115645}{1.44}{GW250208_035106}{1.76}{GW250226_224838}{1.47}{GW250227_001245}{1.25}{GW250326_015406}{1.21}{GW250629_121304}{1.88}{GW250701_203440}{1.53}{GW250701_231746}{0.91}{GW250712_142532}{1.32}{GW250726_082815}{1.49}{GW250727_180329}{1.38}{GW250727_200148}{1.33}{GW250813_021200}{2.16}{GW250827_012757}{1.95}{GW250904_033307}{1.26}{GW250904_102208}{1.36}{GW251031_185915}{1.84}{GW251105_125919}{1.50}{GW251108_191328}{1.47}{GW251116_232221}{1.49}{GW251117_213833}{1.60}}[\textcolor{red}{???}]}
\DeclareRobustCommand{\tiltoneinfinitySURSEVENDQFOURplus}[1]{\IfEqCase{#1}{{GW250205_215215}{0.81}{GW250207_115645}{1.14}{GW250208_035106}{0.96}{GW250226_224838}{1.07}{GW250227_001245}{1.09}{GW250326_015406}{1.07}{GW250629_121304}{0.88}{GW250701_203440}{1.03}{GW250701_231746}{0.19}{GW250712_142532}{1.10}{GW250726_082815}{1.06}{GW250727_180329}{0.75}{GW250727_200148}{1.13}{GW250813_021200}{0.68}{GW250827_012757}{0.84}{GW250904_033307}{1.08}{GW250904_102208}{1.05}{GW251031_185915}{0.90}{GW251105_125919}{1.07}{GW251108_191328}{1.09}{GW251116_232221}{1.07}{GW251117_213833}{1.03}}[\textcolor{red}{???}]}
\DeclareRobustCommand{\tilttwoinfinitySURSEVENDQFOURminus}[1]{\IfEqCase{#1}{{GW250205_215215}{1.17}{GW250207_115645}{0.94}{GW250208_035106}{1.14}{GW250226_224838}{1.06}{GW250227_001245}{0.96}{GW250326_015406}{0.93}{GW250629_121304}{1.17}{GW250701_203440}{0.96}{GW250701_231746}{1.06}{GW250712_142532}{0.91}{GW250726_082815}{1.04}{GW250727_180329}{0.97}{GW250727_200148}{0.98}{GW250813_021200}{1.16}{GW250827_012757}{1.18}{GW250904_033307}{0.92}{GW250904_102208}{0.99}{GW251031_185915}{1.06}{GW251105_125919}{1.03}{GW251108_191328}{1.00}{GW251116_232221}{1.05}{GW251117_213833}{1.07}}[\textcolor{red}{???}]}
\DeclareRobustCommand{\tilttwoinfinitySURSEVENDQFOURmed}[1]{\IfEqCase{#1}{{GW250205_215215}{1.85}{GW250207_115645}{1.36}{GW250208_035106}{1.69}{GW250226_224838}{1.59}{GW250227_001245}{1.36}{GW250326_015406}{1.30}{GW250629_121304}{1.70}{GW250701_203440}{1.56}{GW250701_231746}{1.54}{GW250712_142532}{1.28}{GW250726_082815}{1.52}{GW250727_180329}{1.38}{GW250727_200148}{1.43}{GW250813_021200}{1.95}{GW250827_012757}{1.82}{GW250904_033307}{1.30}{GW250904_102208}{1.43}{GW251031_185915}{1.53}{GW251105_125919}{1.50}{GW251108_191328}{1.40}{GW251116_232221}{1.67}{GW251117_213833}{1.59}}[\textcolor{red}{???}]}
\DeclareRobustCommand{\tilttwoinfinitySURSEVENDQFOURplus}[1]{\IfEqCase{#1}{{GW250205_215215}{0.93}{GW250207_115645}{1.16}{GW250208_035106}{1.03}{GW250226_224838}{1.03}{GW250227_001245}{1.18}{GW250326_015406}{1.19}{GW250629_121304}{1.01}{GW250701_203440}{1.01}{GW250701_231746}{1.08}{GW250712_142532}{1.21}{GW250726_082815}{1.10}{GW250727_180329}{1.16}{GW250727_200148}{1.13}{GW250813_021200}{0.82}{GW250827_012757}{0.93}{GW250904_033307}{1.18}{GW250904_102208}{1.15}{GW251031_185915}{1.11}{GW251105_125919}{1.11}{GW251108_191328}{1.16}{GW251116_232221}{0.99}{GW251117_213833}{1.05}}[\textcolor{red}{???}]}
\DeclareRobustCommand{\spinonezinfinitySURSEVENDQFOURminus}[1]{\IfEqCase{#1}{{GW250205_215215}{0.51}{GW250207_115645}{0.07}{GW250208_035106}{0.51}{GW250226_224838}{0.36}{GW250227_001245}{0.31}{GW250326_015406}{0.33}{GW250629_121304}{0.54}{GW250701_203440}{0.25}{GW250701_231746}{0.09}{GW250712_142532}{0.32}{GW250726_082815}{0.34}{GW250727_180329}{0.31}{GW250727_200148}{0.28}{GW250813_021200}{0.39}{GW250827_012757}{0.47}{GW250904_033307}{0.27}{GW250904_102208}{0.29}{GW251031_185915}{0.50}{GW251105_125919}{0.28}{GW251108_191328}{0.37}{GW251116_232221}{0.25}{GW251117_213833}{0.39}}[\textcolor{red}{???}]}
\DeclareRobustCommand{\spinonezinfinitySURSEVENDQFOURmed}[1]{\IfEqCase{#1}{{GW250205_215215}{-0.13}{GW250207_115645}{0.00}{GW250208_035106}{-0.04}{GW250226_224838}{0.02}{GW250227_001245}{0.09}{GW250326_015406}{0.12}{GW250629_121304}{-0.09}{GW250701_203440}{0.00}{GW250701_231746}{0.38}{GW250712_142532}{0.06}{GW250726_082815}{0.01}{GW250727_180329}{0.09}{GW250727_200148}{0.05}{GW250813_021200}{-0.19}{GW250827_012757}{-0.10}{GW250904_033307}{0.07}{GW250904_102208}{0.05}{GW251031_185915}{-0.07}{GW251105_125919}{0.01}{GW251108_191328}{0.02}{GW251116_232221}{0.01}{GW251117_213833}{-0.00}}[\textcolor{red}{???}]}
\DeclareRobustCommand{\spinonezinfinitySURSEVENDQFOURplus}[1]{\IfEqCase{#1}{{GW250205_215215}{0.34}{GW250207_115645}{0.07}{GW250208_035106}{0.37}{GW250226_224838}{0.41}{GW250227_001245}{0.44}{GW250326_015406}{0.46}{GW250629_121304}{0.39}{GW250701_203440}{0.25}{GW250701_231746}{0.08}{GW250712_142532}{0.45}{GW250726_082815}{0.40}{GW250727_180329}{0.27}{GW250727_200148}{0.42}{GW250813_021200}{0.27}{GW250827_012757}{0.29}{GW250904_033307}{0.39}{GW250904_102208}{0.41}{GW251031_185915}{0.31}{GW251105_125919}{0.34}{GW251108_191328}{0.40}{GW251116_232221}{0.26}{GW251117_213833}{0.35}}[\textcolor{red}{???}]}
\DeclareRobustCommand{\spintwozinfinitySURSEVENDQFOURminus}[1]{\IfEqCase{#1}{{GW250205_215215}{0.58}{GW250207_115645}{0.06}{GW250208_035106}{0.57}{GW250226_224838}{0.48}{GW250227_001245}{0.44}{GW250326_015406}{0.44}{GW250629_121304}{0.58}{GW250701_203440}{0.39}{GW250701_231746}{0.44}{GW250712_142532}{0.42}{GW250726_082815}{0.49}{GW250727_180329}{0.43}{GW250727_200148}{0.41}{GW250813_021200}{0.44}{GW250827_012757}{0.55}{GW250904_033307}{0.39}{GW250904_102208}{0.46}{GW251031_185915}{0.52}{GW251105_125919}{0.46}{GW251108_191328}{0.45}{GW251116_232221}{0.39}{GW251117_213833}{0.45}}[\textcolor{red}{???}]}
\DeclareRobustCommand{\spintwozinfinitySURSEVENDQFOURmed}[1]{\IfEqCase{#1}{{GW250205_215215}{-0.09}{GW250207_115645}{0.01}{GW250208_035106}{-0.02}{GW250226_224838}{-0.00}{GW250227_001245}{0.05}{GW250326_015406}{0.07}{GW250629_121304}{-0.03}{GW250701_203440}{0.00}{GW250701_231746}{0.00}{GW250712_142532}{0.08}{GW250726_082815}{0.01}{GW250727_180329}{0.05}{GW250727_200148}{0.03}{GW250813_021200}{-0.11}{GW250827_012757}{-0.07}{GW250904_033307}{0.07}{GW250904_102208}{0.03}{GW251031_185915}{0.01}{GW251105_125919}{0.01}{GW251108_191328}{0.04}{GW251116_232221}{-0.01}{GW251117_213833}{-0.00}}[\textcolor{red}{???}]}
\DeclareRobustCommand{\spintwozinfinitySURSEVENDQFOURplus}[1]{\IfEqCase{#1}{{GW250205_215215}{0.44}{GW250207_115645}{0.10}{GW250208_035106}{0.47}{GW250226_224838}{0.46}{GW250227_001245}{0.55}{GW250326_015406}{0.57}{GW250629_121304}{0.51}{GW250701_203440}{0.41}{GW250701_231746}{0.47}{GW250712_142532}{0.56}{GW250726_082815}{0.49}{GW250727_180329}{0.57}{GW250727_200148}{0.48}{GW250813_021200}{0.31}{GW250827_012757}{0.42}{GW250904_033307}{0.54}{GW250904_102208}{0.49}{GW251031_185915}{0.56}{GW251105_125919}{0.50}{GW251108_191328}{0.57}{GW251116_232221}{0.30}{GW251117_213833}{0.43}}[\textcolor{red}{???}]}
\DeclareRobustCommand{\chieffinfinitySURSEVENDQFOURminus}[1]{\IfEqCase{#1}{{GW250205_215215}{0.28}{GW250207_115645}{0.03}{GW250208_035106}{0.32}{GW250226_224838}{0.23}{GW250227_001245}{0.21}{GW250326_015406}{0.23}{GW250629_121304}{0.34}{GW250701_203440}{0.14}{GW250701_231746}{0.06}{GW250712_142532}{0.24}{GW250726_082815}{0.23}{GW250727_180329}{0.16}{GW250727_200148}{0.18}{GW250813_021200}{0.15}{GW250827_012757}{0.24}{GW250904_033307}{0.19}{GW250904_102208}{0.20}{GW251031_185915}{0.33}{GW251105_125919}{0.19}{GW251108_191328}{0.24}{GW251116_232221}{0.14}{GW251117_213833}{0.22}}[\textcolor{red}{???}]}
\DeclareRobustCommand{\chieffinfinitySURSEVENDQFOURmed}[1]{\IfEqCase{#1}{{GW250205_215215}{-0.15}{GW250207_115645}{0.01}{GW250208_035106}{-0.05}{GW250226_224838}{0.02}{GW250227_001245}{0.11}{GW250326_015406}{0.14}{GW250629_121304}{-0.09}{GW250701_203440}{0.01}{GW250701_231746}{0.30}{GW250712_142532}{0.11}{GW250726_082815}{0.03}{GW250727_180329}{0.10}{GW250727_200148}{0.07}{GW250813_021200}{-0.18}{GW250827_012757}{-0.12}{GW250904_033307}{0.11}{GW250904_102208}{0.07}{GW251031_185915}{-0.05}{GW251105_125919}{0.02}{GW251108_191328}{0.05}{GW251116_232221}{-0.00}{GW251117_213833}{-0.00}}[\textcolor{red}{???}]}
\DeclareRobustCommand{\chieffinfinitySURSEVENDQFOURplus}[1]{\IfEqCase{#1}{{GW250205_215215}{0.24}{GW250207_115645}{0.03}{GW250208_035106}{0.25}{GW250226_224838}{0.22}{GW250227_001245}{0.22}{GW250326_015406}{0.23}{GW250629_121304}{0.28}{GW250701_203440}{0.14}{GW250701_231746}{0.06}{GW250712_142532}{0.23}{GW250726_082815}{0.22}{GW250727_180329}{0.16}{GW250727_200148}{0.20}{GW250813_021200}{0.13}{GW250827_012757}{0.21}{GW250904_033307}{0.19}{GW250904_102208}{0.20}{GW251031_185915}{0.25}{GW251105_125919}{0.19}{GW251108_191328}{0.24}{GW251116_232221}{0.12}{GW251117_213833}{0.20}}[\textcolor{red}{???}]}
\DeclareRobustCommand{\chipinfinitySURSEVENDQFOURminus}[1]{\IfEqCase{#1}{{GW250205_215215}{0.32}{GW250207_115645}{0.04}{GW250208_035106}{0.30}{GW250226_224838}{0.33}{GW250227_001245}{0.30}{GW250326_015406}{0.33}{GW250629_121304}{0.33}{GW250701_203440}{0.24}{GW250701_231746}{0.17}{GW250712_142532}{0.31}{GW250726_082815}{0.31}{GW250727_180329}{0.41}{GW250727_200148}{0.30}{GW250813_021200}{0.26}{GW250827_012757}{0.30}{GW250904_033307}{0.28}{GW250904_102208}{0.31}{GW251031_185915}{0.25}{GW251105_125919}{0.25}{GW251108_191328}{0.30}{GW251116_232221}{0.25}{GW251117_213833}{0.30}}[\textcolor{red}{???}]}
\DeclareRobustCommand{\chipinfinitySURSEVENDQFOURmed}[1]{\IfEqCase{#1}{{GW250205_215215}{0.44}{GW250207_115645}{0.05}{GW250208_035106}{0.39}{GW250226_224838}{0.43}{GW250227_001245}{0.40}{GW250326_015406}{0.46}{GW250629_121304}{0.44}{GW250701_203440}{0.31}{GW250701_231746}{0.48}{GW250712_142532}{0.41}{GW250726_082815}{0.40}{GW250727_180329}{0.57}{GW250727_200148}{0.39}{GW250813_021200}{0.39}{GW250827_012757}{0.40}{GW250904_033307}{0.38}{GW250904_102208}{0.40}{GW251031_185915}{0.34}{GW251105_125919}{0.32}{GW251108_191328}{0.39}{GW251116_232221}{0.31}{GW251117_213833}{0.38}}[\textcolor{red}{???}]}
\DeclareRobustCommand{\chipinfinitySURSEVENDQFOURplus}[1]{\IfEqCase{#1}{{GW250205_215215}{0.40}{GW250207_115645}{0.14}{GW250208_035106}{0.43}{GW250226_224838}{0.42}{GW250227_001245}{0.44}{GW250326_015406}{0.40}{GW250629_121304}{0.42}{GW250701_203440}{0.35}{GW250701_231746}{0.15}{GW250712_142532}{0.42}{GW250726_082815}{0.44}{GW250727_180329}{0.34}{GW250727_200148}{0.44}{GW250813_021200}{0.35}{GW250827_012757}{0.42}{GW250904_033307}{0.42}{GW250904_102208}{0.45}{GW251031_185915}{0.46}{GW251105_125919}{0.47}{GW251108_191328}{0.44}{GW251116_232221}{0.44}{GW251117_213833}{0.44}}[\textcolor{red}{???}]}
\DeclareRobustCommand{\costiltoneinfinitySURSEVENDQFOURminus}[1]{\IfEqCase{#1}{{GW250205_215215}{0.54}{GW250207_115645}{0.97}{GW250208_035106}{0.73}{GW250226_224838}{0.93}{GW250227_001245}{1.01}{GW250326_015406}{1.01}{GW250629_121304}{0.62}{GW250701_203440}{0.88}{GW250701_231746}{0.16}{GW250712_142532}{1.00}{GW250726_082815}{0.91}{GW250727_180329}{0.72}{GW250727_200148}{1.01}{GW250813_021200}{0.40}{GW250827_012757}{0.57}{GW250904_033307}{1.00}{GW250904_102208}{0.95}{GW251031_185915}{0.65}{GW251105_125919}{0.91}{GW251108_191328}{0.93}{GW251116_232221}{0.91}{GW251117_213833}{0.84}}[\textcolor{red}{???}]}
\DeclareRobustCommand{\costiltoneinfinitySURSEVENDQFOURmed}[1]{\IfEqCase{#1}{{GW250205_215215}{-0.40}{GW250207_115645}{0.13}{GW250208_035106}{-0.18}{GW250226_224838}{0.10}{GW250227_001245}{0.31}{GW250326_015406}{0.36}{GW250629_121304}{-0.31}{GW250701_203440}{0.04}{GW250701_231746}{0.62}{GW250712_142532}{0.24}{GW250726_082815}{0.08}{GW250727_180329}{0.19}{GW250727_200148}{0.24}{GW250813_021200}{-0.55}{GW250827_012757}{-0.37}{GW250904_033307}{0.30}{GW250904_102208}{0.21}{GW251031_185915}{-0.27}{GW251105_125919}{0.07}{GW251108_191328}{0.10}{GW251116_232221}{0.08}{GW251117_213833}{-0.03}}[\textcolor{red}{???}]}
\DeclareRobustCommand{\costiltoneinfinitySURSEVENDQFOURplus}[1]{\IfEqCase{#1}{{GW250205_215215}{1.08}{GW250207_115645}{0.78}{GW250208_035106}{1.01}{GW250226_224838}{0.78}{GW250227_001245}{0.60}{GW250326_015406}{0.57}{GW250629_121304}{1.06}{GW250701_203440}{0.82}{GW250701_231746}{0.17}{GW250712_142532}{0.67}{GW250726_082815}{0.79}{GW250727_180329}{0.55}{GW250727_200148}{0.67}{GW250813_021200}{1.08}{GW250827_012757}{1.06}{GW250904_033307}{0.62}{GW250904_102208}{0.70}{GW251031_185915}{1.01}{GW251105_125919}{0.80}{GW251108_191328}{0.78}{GW251116_232221}{0.79}{GW251117_213833}{0.88}}[\textcolor{red}{???}]}
\DeclareRobustCommand{\costilttwoinfinitySURSEVENDQFOURminus}[1]{\IfEqCase{#1}{{GW250205_215215}{0.66}{GW250207_115645}{1.02}{GW250208_035106}{0.80}{GW250226_224838}{0.85}{GW250227_001245}{1.04}{GW250326_015406}{1.06}{GW250629_121304}{0.78}{GW250701_203440}{0.85}{GW250701_231746}{0.90}{GW250712_142532}{1.08}{GW250726_082815}{0.92}{GW250727_180329}{1.02}{GW250727_200148}{0.98}{GW250813_021200}{0.56}{GW250827_012757}{0.68}{GW250904_033307}{1.06}{GW250904_102208}{0.99}{GW251031_185915}{0.92}{GW251105_125919}{0.93}{GW251108_191328}{1.01}{GW251116_232221}{0.79}{GW251117_213833}{0.86}}[\textcolor{red}{???}]}
\DeclareRobustCommand{\costilttwoinfinitySURSEVENDQFOURmed}[1]{\IfEqCase{#1}{{GW250205_215215}{-0.28}{GW250207_115645}{0.21}{GW250208_035106}{-0.12}{GW250226_224838}{-0.02}{GW250227_001245}{0.21}{GW250326_015406}{0.26}{GW250629_121304}{-0.13}{GW250701_203440}{0.01}{GW250701_231746}{0.03}{GW250712_142532}{0.29}{GW250726_082815}{0.05}{GW250727_180329}{0.19}{GW250727_200148}{0.14}{GW250813_021200}{-0.37}{GW250827_012757}{-0.24}{GW250904_033307}{0.27}{GW250904_102208}{0.14}{GW251031_185915}{0.04}{GW251105_125919}{0.07}{GW251108_191328}{0.17}{GW251116_232221}{-0.10}{GW251117_213833}{-0.02}}[\textcolor{red}{???}]}
\DeclareRobustCommand{\costilttwoinfinitySURSEVENDQFOURplus}[1]{\IfEqCase{#1}{{GW250205_215215}{1.05}{GW250207_115645}{0.71}{GW250208_035106}{0.97}{GW250226_224838}{0.88}{GW250227_001245}{0.71}{GW250326_015406}{0.67}{GW250629_121304}{0.99}{GW250701_203440}{0.81}{GW250701_231746}{0.86}{GW250712_142532}{0.64}{GW250726_082815}{0.84}{GW250727_180329}{0.72}{GW250727_200148}{0.76}{GW250813_021200}{1.07}{GW250827_012757}{1.05}{GW250904_033307}{0.66}{GW250904_102208}{0.76}{GW251031_185915}{0.86}{GW251105_125919}{0.82}{GW251108_191328}{0.75}{GW251116_232221}{0.91}{GW251117_213833}{0.89}}[\textcolor{red}{???}]}
\DeclareRobustCommand{\chieffpreferredSURSEVENDQFOURminus}[1]{\IfEqCase{#1}{{GW250205_215215}{0.28}{GW250207_115645}{0.03}{GW250208_035106}{0.32}{GW250226_224838}{0.23}{GW250227_001245}{0.21}{GW250326_015406}{0.23}{GW250629_121304}{0.34}{GW250701_203440}{0.14}{GW250701_231746}{0.06}{GW250712_142532}{0.24}{GW250717_090104}{0.31}{GW250726_082815}{0.23}{GW250727_180329}{0.16}{GW250727_200148}{0.18}{GW250813_021200}{0.15}{GW250827_012757}{0.24}{GW250830_032709}{0.23}{GW250904_033307}{0.19}{GW250904_102208}{0.20}{GW250912_064008}{0.25}{GW250927_173041}{0.33}{GW250929_002732}{0.27}{GW251013_024414}{0.30}{GW251018_152547}{0.27}{GW251021_032215}{0.30}{GW251031_185915}{0.33}{GW251105_125919}{0.19}{GW251108_191328}{0.24}{GW251116_232221}{0.14}{GW251117_213833}{0.22}}[\textcolor{red}{???}]}
\DeclareRobustCommand{\chieffpreferredSURSEVENDQFOURmed}[1]{\IfEqCase{#1}{{GW250205_215215}{-0.15}{GW250207_115645}{0.01}{GW250208_035106}{-0.05}{GW250226_224838}{0.02}{GW250227_001245}{0.11}{GW250326_015406}{0.14}{GW250629_121304}{-0.09}{GW250701_203440}{0.01}{GW250701_231746}{0.30}{GW250712_142532}{0.11}{GW250717_090104}{-0.04}{GW250726_082815}{0.03}{GW250727_180329}{0.10}{GW250727_200148}{0.07}{GW250813_021200}{-0.18}{GW250827_012757}{-0.12}{GW250830_032709}{0.17}{GW250904_033307}{0.11}{GW250904_102208}{0.07}{GW250912_064008}{0.38}{GW250927_173041}{-0.16}{GW250929_002732}{-0.03}{GW251013_024414}{-0.01}{GW251018_152547}{0.37}{GW251021_032215}{0.12}{GW251031_185915}{-0.05}{GW251105_125919}{0.02}{GW251108_191328}{0.05}{GW251116_232221}{-0.00}{GW251117_213833}{-0.00}}[\textcolor{red}{???}]}
\DeclareRobustCommand{\chieffpreferredSURSEVENDQFOURplus}[1]{\IfEqCase{#1}{{GW250205_215215}{0.24}{GW250207_115645}{0.03}{GW250208_035106}{0.25}{GW250226_224838}{0.22}{GW250227_001245}{0.22}{GW250326_015406}{0.23}{GW250629_121304}{0.28}{GW250701_203440}{0.14}{GW250701_231746}{0.06}{GW250712_142532}{0.23}{GW250717_090104}{0.27}{GW250726_082815}{0.22}{GW250727_180329}{0.16}{GW250727_200148}{0.20}{GW250813_021200}{0.13}{GW250827_012757}{0.21}{GW250830_032709}{0.25}{GW250904_033307}{0.19}{GW250904_102208}{0.20}{GW250912_064008}{0.21}{GW250927_173041}{0.29}{GW250929_002732}{0.25}{GW251013_024414}{0.30}{GW251018_152547}{0.20}{GW251021_032215}{0.29}{GW251031_185915}{0.25}{GW251105_125919}{0.19}{GW251108_191328}{0.24}{GW251116_232221}{0.12}{GW251117_213833}{0.20}}[\textcolor{red}{???}]}
\DeclareRobustCommand{\chippreferredSURSEVENDQFOURminus}[1]{\IfEqCase{#1}{{GW250205_215215}{0.32}{GW250207_115645}{0.04}{GW250208_035106}{0.30}{GW250226_224838}{0.33}{GW250227_001245}{0.30}{GW250326_015406}{0.33}{GW250629_121304}{0.33}{GW250701_203440}{0.24}{GW250701_231746}{0.17}{GW250712_142532}{0.31}{GW250717_090104}{0.37}{GW250726_082815}{0.31}{GW250727_180329}{0.41}{GW250727_200148}{0.30}{GW250813_021200}{0.26}{GW250827_012757}{0.30}{GW250830_032709}{0.23}{GW250904_033307}{0.28}{GW250904_102208}{0.31}{GW250912_064008}{0.32}{GW250927_173041}{0.32}{GW250929_002732}{0.33}{GW251013_024414}{0.32}{GW251018_152547}{0.32}{GW251021_032215}{0.31}{GW251031_185915}{0.25}{GW251105_125919}{0.25}{GW251108_191328}{0.30}{GW251116_232221}{0.25}{GW251117_213833}{0.30}}[\textcolor{red}{???}]}
\DeclareRobustCommand{\chippreferredSURSEVENDQFOURmed}[1]{\IfEqCase{#1}{{GW250205_215215}{0.44}{GW250207_115645}{0.05}{GW250208_035106}{0.39}{GW250226_224838}{0.43}{GW250227_001245}{0.40}{GW250326_015406}{0.46}{GW250629_121304}{0.44}{GW250701_203440}{0.31}{GW250701_231746}{0.48}{GW250712_142532}{0.41}{GW250717_090104}{0.49}{GW250726_082815}{0.40}{GW250727_180329}{0.57}{GW250727_200148}{0.39}{GW250813_021200}{0.39}{GW250827_012757}{0.40}{GW250830_032709}{0.31}{GW250904_033307}{0.38}{GW250904_102208}{0.40}{GW250912_064008}{0.49}{GW250927_173041}{0.44}{GW250929_002732}{0.44}{GW251013_024414}{0.42}{GW251018_152547}{0.49}{GW251021_032215}{0.43}{GW251031_185915}{0.34}{GW251105_125919}{0.32}{GW251108_191328}{0.39}{GW251116_232221}{0.31}{GW251117_213833}{0.38}}[\textcolor{red}{???}]}
\DeclareRobustCommand{\chippreferredSURSEVENDQFOURplus}[1]{\IfEqCase{#1}{{GW250205_215215}{0.40}{GW250207_115645}{0.14}{GW250208_035106}{0.43}{GW250226_224838}{0.42}{GW250227_001245}{0.44}{GW250326_015406}{0.40}{GW250629_121304}{0.42}{GW250701_203440}{0.35}{GW250701_231746}{0.15}{GW250712_142532}{0.42}{GW250717_090104}{0.39}{GW250726_082815}{0.44}{GW250727_180329}{0.34}{GW250727_200148}{0.44}{GW250813_021200}{0.35}{GW250827_012757}{0.42}{GW250830_032709}{0.44}{GW250904_033307}{0.42}{GW250904_102208}{0.45}{GW250912_064008}{0.34}{GW250927_173041}{0.41}{GW250929_002732}{0.43}{GW251013_024414}{0.42}{GW251018_152547}{0.32}{GW251021_032215}{0.41}{GW251031_185915}{0.46}{GW251105_125919}{0.47}{GW251108_191328}{0.44}{GW251116_232221}{0.44}{GW251117_213833}{0.44}}[\textcolor{red}{???}]}
\DeclareRobustCommand{\tiltonepreferredSURSEVENDQFOURminus}[1]{\IfEqCase{#1}{{GW250205_215215}{1.15}{GW250207_115645}{1.00}{GW250208_035106}{1.16}{GW250226_224838}{0.98}{GW250227_001245}{0.83}{GW250326_015406}{0.83}{GW250629_121304}{1.16}{GW250701_203440}{0.99}{GW250701_231746}{0.24}{GW250712_142532}{0.90}{GW250717_090104}{1.06}{GW250726_082815}{0.97}{GW250727_180329}{0.64}{GW250727_200148}{0.90}{GW250813_021200}{1.15}{GW250827_012757}{1.14}{GW250830_032709}{0.70}{GW250904_033307}{0.86}{GW250904_102208}{0.92}{GW250912_064008}{0.54}{GW250927_173041}{1.21}{GW250929_002732}{0.99}{GW251013_024414}{1.05}{GW251018_152547}{0.51}{GW251021_032215}{0.83}{GW251031_185915}{1.11}{GW251105_125919}{0.98}{GW251108_191328}{0.98}{GW251116_232221}{0.98}{GW251117_213833}{1.04}}[\textcolor{red}{???}]}
\DeclareRobustCommand{\tiltonepreferredSURSEVENDQFOURmed}[1]{\IfEqCase{#1}{{GW250205_215215}{1.98}{GW250207_115645}{1.44}{GW250208_035106}{1.76}{GW250226_224838}{1.47}{GW250227_001245}{1.25}{GW250326_015406}{1.21}{GW250629_121304}{1.88}{GW250701_203440}{1.53}{GW250701_231746}{0.91}{GW250712_142532}{1.32}{GW250717_090104}{1.67}{GW250726_082815}{1.49}{GW250727_180329}{1.38}{GW250727_200148}{1.33}{GW250813_021200}{2.16}{GW250827_012757}{1.95}{GW250830_032709}{1.00}{GW250904_033307}{1.26}{GW250904_102208}{1.36}{GW250912_064008}{0.77}{GW250927_173041}{1.98}{GW250929_002732}{1.56}{GW251013_024414}{1.53}{GW251018_152547}{0.76}{GW251021_032215}{1.20}{GW251031_185915}{1.84}{GW251105_125919}{1.50}{GW251108_191328}{1.47}{GW251116_232221}{1.49}{GW251117_213833}{1.60}}[\textcolor{red}{???}]}
\DeclareRobustCommand{\tiltonepreferredSURSEVENDQFOURplus}[1]{\IfEqCase{#1}{{GW250205_215215}{0.81}{GW250207_115645}{1.14}{GW250208_035106}{0.96}{GW250226_224838}{1.07}{GW250227_001245}{1.09}{GW250326_015406}{1.07}{GW250629_121304}{0.88}{GW250701_203440}{1.03}{GW250701_231746}{0.19}{GW250712_142532}{1.10}{GW250717_090104}{0.98}{GW250726_082815}{1.06}{GW250727_180329}{0.75}{GW250727_200148}{1.13}{GW250813_021200}{0.68}{GW250827_012757}{0.84}{GW250830_032709}{1.08}{GW250904_033307}{1.08}{GW250904_102208}{1.05}{GW250912_064008}{0.73}{GW250927_173041}{0.84}{GW250929_002732}{1.06}{GW251013_024414}{1.08}{GW251018_152547}{0.63}{GW251021_032215}{1.21}{GW251031_185915}{0.90}{GW251105_125919}{1.07}{GW251108_191328}{1.09}{GW251116_232221}{1.07}{GW251117_213833}{1.03}}[\textcolor{red}{???}]}
\DeclareRobustCommand{\tilttwopreferredSURSEVENDQFOURminus}[1]{\IfEqCase{#1}{{GW250205_215215}{1.17}{GW250207_115645}{0.94}{GW250208_035106}{1.14}{GW250226_224838}{1.06}{GW250227_001245}{0.96}{GW250326_015406}{0.93}{GW250629_121304}{1.17}{GW250701_203440}{0.96}{GW250701_231746}{1.06}{GW250712_142532}{0.91}{GW250717_090104}{1.13}{GW250726_082815}{1.04}{GW250727_180329}{0.97}{GW250727_200148}{0.98}{GW250813_021200}{1.16}{GW250827_012757}{1.18}{GW250830_032709}{0.98}{GW250904_033307}{0.92}{GW250904_102208}{0.99}{GW250912_064008}{0.79}{GW250927_173041}{1.23}{GW250929_002732}{1.15}{GW251013_024414}{1.13}{GW251018_152547}{0.95}{GW251021_032215}{0.99}{GW251031_185915}{1.06}{GW251105_125919}{1.03}{GW251108_191328}{1.00}{GW251116_232221}{1.05}{GW251117_213833}{1.07}}[\textcolor{red}{???}]}
\DeclareRobustCommand{\tilttwopreferredSURSEVENDQFOURmed}[1]{\IfEqCase{#1}{{GW250205_215215}{1.85}{GW250207_115645}{1.36}{GW250208_035106}{1.69}{GW250226_224838}{1.59}{GW250227_001245}{1.36}{GW250326_015406}{1.30}{GW250629_121304}{1.70}{GW250701_203440}{1.56}{GW250701_231746}{1.54}{GW250712_142532}{1.28}{GW250717_090104}{1.66}{GW250726_082815}{1.52}{GW250727_180329}{1.38}{GW250727_200148}{1.43}{GW250813_021200}{1.95}{GW250827_012757}{1.82}{GW250830_032709}{1.36}{GW250904_033307}{1.30}{GW250904_102208}{1.43}{GW250912_064008}{1.09}{GW250927_173041}{1.87}{GW250929_002732}{1.79}{GW251013_024414}{1.67}{GW251018_152547}{1.35}{GW251021_032215}{1.39}{GW251031_185915}{1.53}{GW251105_125919}{1.50}{GW251108_191328}{1.40}{GW251116_232221}{1.67}{GW251117_213833}{1.59}}[\textcolor{red}{???}]}
\DeclareRobustCommand{\tilttwopreferredSURSEVENDQFOURplus}[1]{\IfEqCase{#1}{{GW250205_215215}{0.93}{GW250207_115645}{1.16}{GW250208_035106}{1.03}{GW250226_224838}{1.03}{GW250227_001245}{1.18}{GW250326_015406}{1.19}{GW250629_121304}{1.01}{GW250701_203440}{1.01}{GW250701_231746}{1.08}{GW250712_142532}{1.21}{GW250717_090104}{1.06}{GW250726_082815}{1.10}{GW250727_180329}{1.16}{GW250727_200148}{1.13}{GW250813_021200}{0.82}{GW250827_012757}{0.93}{GW250830_032709}{1.20}{GW250904_033307}{1.18}{GW250904_102208}{1.15}{GW250912_064008}{1.26}{GW250927_173041}{0.94}{GW250929_002732}{0.97}{GW251013_024414}{1.04}{GW251018_152547}{1.19}{GW251021_032215}{1.19}{GW251031_185915}{1.11}{GW251105_125919}{1.11}{GW251108_191328}{1.16}{GW251116_232221}{0.99}{GW251117_213833}{1.05}}[\textcolor{red}{???}]}
\DeclareRobustCommand{\costiltonepreferredSURSEVENDQFOURminus}[1]{\IfEqCase{#1}{{GW250205_215215}{0.54}{GW250207_115645}{0.97}{GW250208_035106}{0.73}{GW250226_224838}{0.93}{GW250227_001245}{1.01}{GW250326_015406}{1.01}{GW250629_121304}{0.62}{GW250701_203440}{0.88}{GW250701_231746}{0.16}{GW250712_142532}{1.00}{GW250717_090104}{0.78}{GW250726_082815}{0.91}{GW250727_180329}{0.72}{GW250727_200148}{1.01}{GW250813_021200}{0.40}{GW250827_012757}{0.57}{GW250830_032709}{1.02}{GW250904_033307}{1.00}{GW250904_102208}{0.95}{GW250912_064008}{0.65}{GW250927_173041}{0.55}{GW250929_002732}{0.88}{GW251013_024414}{0.90}{GW251018_152547}{0.55}{GW251021_032215}{1.10}{GW251031_185915}{0.65}{GW251105_125919}{0.91}{GW251108_191328}{0.93}{GW251116_232221}{0.91}{GW251117_213833}{0.84}}[\textcolor{red}{???}]}
\DeclareRobustCommand{\costiltonepreferredSURSEVENDQFOURmed}[1]{\IfEqCase{#1}{{GW250205_215215}{-0.40}{GW250207_115645}{0.13}{GW250208_035106}{-0.18}{GW250226_224838}{0.10}{GW250227_001245}{0.31}{GW250326_015406}{0.36}{GW250629_121304}{-0.31}{GW250701_203440}{0.04}{GW250701_231746}{0.62}{GW250712_142532}{0.24}{GW250717_090104}{-0.10}{GW250726_082815}{0.08}{GW250727_180329}{0.19}{GW250727_200148}{0.24}{GW250813_021200}{-0.55}{GW250827_012757}{-0.37}{GW250830_032709}{0.54}{GW250904_033307}{0.30}{GW250904_102208}{0.21}{GW250912_064008}{0.72}{GW250927_173041}{-0.40}{GW250929_002732}{0.01}{GW251013_024414}{0.04}{GW251018_152547}{0.72}{GW251021_032215}{0.36}{GW251031_185915}{-0.27}{GW251105_125919}{0.07}{GW251108_191328}{0.10}{GW251116_232221}{0.08}{GW251117_213833}{-0.03}}[\textcolor{red}{???}]}
\DeclareRobustCommand{\costiltonepreferredSURSEVENDQFOURplus}[1]{\IfEqCase{#1}{{GW250205_215215}{1.08}{GW250207_115645}{0.78}{GW250208_035106}{1.01}{GW250226_224838}{0.78}{GW250227_001245}{0.60}{GW250326_015406}{0.57}{GW250629_121304}{1.06}{GW250701_203440}{0.82}{GW250701_231746}{0.17}{GW250712_142532}{0.67}{GW250717_090104}{0.92}{GW250726_082815}{0.79}{GW250727_180329}{0.55}{GW250727_200148}{0.67}{GW250813_021200}{1.08}{GW250827_012757}{1.06}{GW250830_032709}{0.41}{GW250904_033307}{0.62}{GW250904_102208}{0.70}{GW250912_064008}{0.25}{GW250927_173041}{1.11}{GW250929_002732}{0.83}{GW251013_024414}{0.84}{GW251018_152547}{0.25}{GW251021_032215}{0.57}{GW251031_185915}{1.01}{GW251105_125919}{0.80}{GW251108_191328}{0.78}{GW251116_232221}{0.79}{GW251117_213833}{0.88}}[\textcolor{red}{???}]}
\DeclareRobustCommand{\costilttwopreferredSURSEVENDQFOURminus}[1]{\IfEqCase{#1}{{GW250205_215215}{0.66}{GW250207_115645}{1.02}{GW250208_035106}{0.80}{GW250226_224838}{0.85}{GW250227_001245}{1.04}{GW250326_015406}{1.06}{GW250629_121304}{0.78}{GW250701_203440}{0.85}{GW250701_231746}{0.90}{GW250712_142532}{1.08}{GW250717_090104}{0.82}{GW250726_082815}{0.92}{GW250727_180329}{1.02}{GW250727_200148}{0.98}{GW250813_021200}{0.56}{GW250827_012757}{0.68}{GW250830_032709}{1.04}{GW250904_033307}{1.06}{GW250904_102208}{0.99}{GW250912_064008}{1.16}{GW250927_173041}{0.65}{GW250929_002732}{0.71}{GW251013_024414}{0.81}{GW251018_152547}{1.04}{GW251021_032215}{1.03}{GW251031_185915}{0.92}{GW251105_125919}{0.93}{GW251108_191328}{1.01}{GW251116_232221}{0.79}{GW251117_213833}{0.86}}[\textcolor{red}{???}]}
\DeclareRobustCommand{\costilttwopreferredSURSEVENDQFOURmed}[1]{\IfEqCase{#1}{{GW250205_215215}{-0.28}{GW250207_115645}{0.21}{GW250208_035106}{-0.12}{GW250226_224838}{-0.02}{GW250227_001245}{0.21}{GW250326_015406}{0.26}{GW250629_121304}{-0.13}{GW250701_203440}{0.01}{GW250701_231746}{0.03}{GW250712_142532}{0.29}{GW250717_090104}{-0.09}{GW250726_082815}{0.05}{GW250727_180329}{0.19}{GW250727_200148}{0.14}{GW250813_021200}{-0.37}{GW250827_012757}{-0.24}{GW250830_032709}{0.21}{GW250904_033307}{0.27}{GW250904_102208}{0.14}{GW250912_064008}{0.47}{GW250927_173041}{-0.29}{GW250929_002732}{-0.22}{GW251013_024414}{-0.09}{GW251018_152547}{0.22}{GW251021_032215}{0.18}{GW251031_185915}{0.04}{GW251105_125919}{0.07}{GW251108_191328}{0.17}{GW251116_232221}{-0.10}{GW251117_213833}{-0.02}}[\textcolor{red}{???}]}
\DeclareRobustCommand{\costilttwopreferredSURSEVENDQFOURplus}[1]{\IfEqCase{#1}{{GW250205_215215}{1.05}{GW250207_115645}{0.71}{GW250208_035106}{0.97}{GW250226_224838}{0.88}{GW250227_001245}{0.71}{GW250326_015406}{0.67}{GW250629_121304}{0.99}{GW250701_203440}{0.81}{GW250701_231746}{0.86}{GW250712_142532}{0.64}{GW250717_090104}{0.95}{GW250726_082815}{0.84}{GW250727_180329}{0.72}{GW250727_200148}{0.76}{GW250813_021200}{1.07}{GW250827_012757}{1.05}{GW250830_032709}{0.72}{GW250904_033307}{0.66}{GW250904_102208}{0.76}{GW250912_064008}{0.49}{GW250927_173041}{1.09}{GW250929_002732}{1.02}{GW251013_024414}{0.95}{GW251018_152547}{0.70}{GW251021_032215}{0.74}{GW251031_185915}{0.86}{GW251105_125919}{0.82}{GW251108_191328}{0.75}{GW251116_232221}{0.91}{GW251117_213833}{0.89}}[\textcolor{red}{???}]}
\DeclareRobustCommand{\tiltoneinfinityonlyprecavgSURSEVENDQFOURminus}[1]{\IfEqCase{#1}{{GW250717_090104}{1.06}{GW250830_032709}{0.70}{GW250912_064008}{0.54}{GW250927_173041}{1.21}{GW250929_002732}{0.99}{GW251013_024414}{1.05}{GW251018_152547}{0.51}{GW251021_032215}{0.83}}[\textcolor{red}{???}]}
\DeclareRobustCommand{\tiltoneinfinityonlyprecavgSURSEVENDQFOURmed}[1]{\IfEqCase{#1}{{GW250717_090104}{1.67}{GW250830_032709}{1.00}{GW250912_064008}{0.77}{GW250927_173041}{1.98}{GW250929_002732}{1.56}{GW251013_024414}{1.53}{GW251018_152547}{0.76}{GW251021_032215}{1.20}}[\textcolor{red}{???}]}
\DeclareRobustCommand{\tiltoneinfinityonlyprecavgSURSEVENDQFOURplus}[1]{\IfEqCase{#1}{{GW250717_090104}{0.98}{GW250830_032709}{1.08}{GW250912_064008}{0.73}{GW250927_173041}{0.84}{GW250929_002732}{1.06}{GW251013_024414}{1.08}{GW251018_152547}{0.63}{GW251021_032215}{1.21}}[\textcolor{red}{???}]}
\DeclareRobustCommand{\tilttwoinfinityonlyprecavgSURSEVENDQFOURminus}[1]{\IfEqCase{#1}{{GW250717_090104}{1.13}{GW250830_032709}{0.98}{GW250912_064008}{0.79}{GW250927_173041}{1.23}{GW250929_002732}{1.15}{GW251013_024414}{1.13}{GW251018_152547}{0.95}{GW251021_032215}{0.99}}[\textcolor{red}{???}]}
\DeclareRobustCommand{\tilttwoinfinityonlyprecavgSURSEVENDQFOURmed}[1]{\IfEqCase{#1}{{GW250717_090104}{1.66}{GW250830_032709}{1.36}{GW250912_064008}{1.09}{GW250927_173041}{1.87}{GW250929_002732}{1.79}{GW251013_024414}{1.67}{GW251018_152547}{1.35}{GW251021_032215}{1.39}}[\textcolor{red}{???}]}
\DeclareRobustCommand{\tilttwoinfinityonlyprecavgSURSEVENDQFOURplus}[1]{\IfEqCase{#1}{{GW250717_090104}{1.06}{GW250830_032709}{1.20}{GW250912_064008}{1.26}{GW250927_173041}{0.94}{GW250929_002732}{0.97}{GW251013_024414}{1.04}{GW251018_152547}{1.19}{GW251021_032215}{1.19}}[\textcolor{red}{???}]}
\DeclareRobustCommand{\spinonezinfinityonlyprecavgSURSEVENDQFOURminus}[1]{\IfEqCase{#1}{{GW250717_090104}{0.50}{GW250830_032709}{0.26}{GW250912_064008}{0.46}{GW250927_173041}{0.56}{GW250929_002732}{0.44}{GW251013_024414}{0.44}{GW251018_152547}{0.47}{GW251021_032215}{0.38}}[\textcolor{red}{???}]}
\DeclareRobustCommand{\spinonezinfinityonlyprecavgSURSEVENDQFOURmed}[1]{\IfEqCase{#1}{{GW250717_090104}{-0.02}{GW250830_032709}{0.18}{GW250912_064008}{0.48}{GW250927_173041}{-0.14}{GW250929_002732}{0.00}{GW251013_024414}{0.01}{GW251018_152547}{0.52}{GW251021_032215}{0.11}}[\textcolor{red}{???}]}
\DeclareRobustCommand{\spinonezinfinityonlyprecavgSURSEVENDQFOURplus}[1]{\IfEqCase{#1}{{GW250717_090104}{0.42}{GW250830_032709}{0.43}{GW250912_064008}{0.35}{GW250927_173041}{0.38}{GW250929_002732}{0.42}{GW251013_024414}{0.49}{GW251018_152547}{0.31}{GW251021_032215}{0.51}}[\textcolor{red}{???}]}
\DeclareRobustCommand{\spintwozinfinityonlyprecavgSURSEVENDQFOURminus}[1]{\IfEqCase{#1}{{GW250717_090104}{0.57}{GW250830_032709}{0.47}{GW250912_064008}{0.45}{GW250927_173041}{0.60}{GW250929_002732}{0.58}{GW251013_024414}{0.57}{GW251018_152547}{0.47}{GW251021_032215}{0.49}}[\textcolor{red}{???}]}
\DeclareRobustCommand{\spintwozinfinityonlyprecavgSURSEVENDQFOURmed}[1]{\IfEqCase{#1}{{GW250717_090104}{-0.02}{GW250830_032709}{0.05}{GW250912_064008}{0.19}{GW250927_173041}{-0.09}{GW250929_002732}{-0.06}{GW251013_024414}{-0.02}{GW251018_152547}{0.06}{GW251021_032215}{0.04}}[\textcolor{red}{???}]}
\DeclareRobustCommand{\spintwozinfinityonlyprecavgSURSEVENDQFOURplus}[1]{\IfEqCase{#1}{{GW250717_090104}{0.48}{GW250830_032709}{0.59}{GW250912_064008}{0.57}{GW250927_173041}{0.47}{GW250929_002732}{0.43}{GW251013_024414}{0.49}{GW251018_152547}{0.60}{GW251021_032215}{0.59}}[\textcolor{red}{???}]}
\DeclareRobustCommand{\chieffinfinityonlyprecavgSURSEVENDQFOURminus}[1]{\IfEqCase{#1}{{GW250717_090104}{0.31}{GW250830_032709}{0.23}{GW250912_064008}{0.25}{GW250927_173041}{0.33}{GW250929_002732}{0.27}{GW251013_024414}{0.30}{GW251018_152547}{0.27}{GW251021_032215}{0.30}}[\textcolor{red}{???}]}
\DeclareRobustCommand{\chieffinfinityonlyprecavgSURSEVENDQFOURmed}[1]{\IfEqCase{#1}{{GW250717_090104}{-0.04}{GW250830_032709}{0.17}{GW250912_064008}{0.38}{GW250927_173041}{-0.16}{GW250929_002732}{-0.03}{GW251013_024414}{-0.01}{GW251018_152547}{0.37}{GW251021_032215}{0.12}}[\textcolor{red}{???}]}
\DeclareRobustCommand{\chieffinfinityonlyprecavgSURSEVENDQFOURplus}[1]{\IfEqCase{#1}{{GW250717_090104}{0.27}{GW250830_032709}{0.25}{GW250912_064008}{0.21}{GW250927_173041}{0.29}{GW250929_002732}{0.25}{GW251013_024414}{0.30}{GW251018_152547}{0.20}{GW251021_032215}{0.29}}[\textcolor{red}{???}]}
\DeclareRobustCommand{\chipinfinityonlyprecavgSURSEVENDQFOURminus}[1]{\IfEqCase{#1}{{GW250717_090104}{0.37}{GW250830_032709}{0.23}{GW250912_064008}{0.32}{GW250927_173041}{0.32}{GW250929_002732}{0.33}{GW251013_024414}{0.32}{GW251018_152547}{0.32}{GW251021_032215}{0.31}}[\textcolor{red}{???}]}
\DeclareRobustCommand{\chipinfinityonlyprecavgSURSEVENDQFOURmed}[1]{\IfEqCase{#1}{{GW250717_090104}{0.49}{GW250830_032709}{0.31}{GW250912_064008}{0.49}{GW250927_173041}{0.44}{GW250929_002732}{0.44}{GW251013_024414}{0.42}{GW251018_152547}{0.49}{GW251021_032215}{0.43}}[\textcolor{red}{???}]}
\DeclareRobustCommand{\chipinfinityonlyprecavgSURSEVENDQFOURplus}[1]{\IfEqCase{#1}{{GW250717_090104}{0.39}{GW250830_032709}{0.44}{GW250912_064008}{0.34}{GW250927_173041}{0.41}{GW250929_002732}{0.43}{GW251013_024414}{0.42}{GW251018_152547}{0.32}{GW251021_032215}{0.41}}[\textcolor{red}{???}]}
\DeclareRobustCommand{\costiltoneinfinityonlyprecavgSURSEVENDQFOURminus}[1]{\IfEqCase{#1}{{GW250717_090104}{0.78}{GW250830_032709}{1.02}{GW250912_064008}{0.65}{GW250927_173041}{0.55}{GW250929_002732}{0.88}{GW251013_024414}{0.90}{GW251018_152547}{0.55}{GW251021_032215}{1.10}}[\textcolor{red}{???}]}
\DeclareRobustCommand{\costiltoneinfinityonlyprecavgSURSEVENDQFOURmed}[1]{\IfEqCase{#1}{{GW250717_090104}{-0.10}{GW250830_032709}{0.54}{GW250912_064008}{0.72}{GW250927_173041}{-0.40}{GW250929_002732}{0.01}{GW251013_024414}{0.04}{GW251018_152547}{0.72}{GW251021_032215}{0.36}}[\textcolor{red}{???}]}
\DeclareRobustCommand{\costiltoneinfinityonlyprecavgSURSEVENDQFOURplus}[1]{\IfEqCase{#1}{{GW250717_090104}{0.92}{GW250830_032709}{0.41}{GW250912_064008}{0.25}{GW250927_173041}{1.11}{GW250929_002732}{0.83}{GW251013_024414}{0.84}{GW251018_152547}{0.25}{GW251021_032215}{0.57}}[\textcolor{red}{???}]}
\DeclareRobustCommand{\costilttwoinfinityonlyprecavgSURSEVENDQFOURminus}[1]{\IfEqCase{#1}{{GW250717_090104}{0.82}{GW250830_032709}{1.04}{GW250912_064008}{1.16}{GW250927_173041}{0.65}{GW250929_002732}{0.71}{GW251013_024414}{0.81}{GW251018_152547}{1.04}{GW251021_032215}{1.03}}[\textcolor{red}{???}]}
\DeclareRobustCommand{\costilttwoinfinityonlyprecavgSURSEVENDQFOURmed}[1]{\IfEqCase{#1}{{GW250717_090104}{-0.09}{GW250830_032709}{0.21}{GW250912_064008}{0.47}{GW250927_173041}{-0.29}{GW250929_002732}{-0.22}{GW251013_024414}{-0.09}{GW251018_152547}{0.22}{GW251021_032215}{0.18}}[\textcolor{red}{???}]}
\DeclareRobustCommand{\costilttwoinfinityonlyprecavgSURSEVENDQFOURplus}[1]{\IfEqCase{#1}{{GW250717_090104}{0.95}{GW250830_032709}{0.72}{GW250912_064008}{0.49}{GW250927_173041}{1.09}{GW250929_002732}{1.02}{GW251013_024414}{0.95}{GW251018_152547}{0.70}{GW251021_032215}{0.74}}[\textcolor{red}{???}]}

\input{macros__pe_macros_gwtc4point1}
\newcommand{\skyarealeast}{GW250830_102418}

\newcommand{\skyvolMpccubedleast}{GW250207_115645}
\newcommand{\skyvolMpccubedleastsecond}{GW250830_102418}

\newcommand{\networkoptimalsnrmost}{GW250207_115645}

\newcommand{\chirpmasssourcemost}{GW250208_112702}

\newcommand{\totalmasssourcemost}{GW250208_112702}

\newcommand{\spinonemost}{GW250912_064008}

\newcommand{\luminositydistanceleast}{GW250207_115645}
\newcommand{\luminositydistancemost}{GW250208_112702}
\newcommand{\luminositydistancemostpercent}{33}
\newcommand{\luminositydistancemostsecond}{GW250211_043543}
\newcommand{\luminositydistancemostpercentsecond}{15}

\newcommand{\skyvolMpccubedleastsecondBBH}{GW250830_102418}

\newcommand{\chirpmasssourceleastBBH}{GW250810_142357}

\newcommand{\massonesourceleastBBH}{GW250810_142357}
\newcommand{\massonesourcemostBBH}{GW250711_032725}

\newcommand{\masstwosourceleastBBH}{GW250911_074639}
\newcommand{\masstwosourcemostBBH}{GW250208_112702}

\newcommand{\totalmasssourceleastBBH}{GW250810_142357}
\newcommand{\totalmasssourcemostBBH}{GW250208_112702}

\newcommand{\chieffmostBBH}{GW250912_064008}
\newcommand{\chieffmostsecondBBH}{GW250927_152448}

\newcommand{\chipmostBBH}{GW250211_022546}
\newcommand{\chipmostsecondBBH}{GW250701_231746}

\newcommand{\spinonemostBBH}{GW250912_064008}
\newcommand{\spinonemostsecondBBH}{GW250908_143428}

\newcommand{\luminositydistanceleastBBH}{GW250207_115645}

\newcommand{\finalspinmostBBH}{GW250912_064008}

\DeclareRobustCommand{\CONFUSIONFARONLY}{\reviewed{0}}

\DeclareRobustCommand{\CONFUSIONPASTROONLY}{\reviewed{33}}

\DeclareRobustCommand{\CONFUSIONNEITHER}{\reviewed{1322}}

\newcommand{\scimma}{SCiMMA Hopskotch}

\DeclareRobustCommand{\systematicsJS}[1]{%
  \reviewed{%
    \IfEqCase{#1}{%
      {GW250207_115645}{0.06}%
      {GW250331_013448}{0.05}%
      {GW250701_231746}{0.33}%
      {GW250711_032725}{0.05}%
      {GW250727_180329}{0.08}%
      {GW251018_152547}{0.07}%
    }[???]%
  }%
}

\DeclareRobustCommand{\systematicsMedianShift}[1]{%
  \reviewed{%
    \IfEqCase{#1}{%
      {GW250207_115645}{0.14}%
      {GW250331_013448}{0.20}%
      {GW250701_231746}{0.62}%
      {GW250711_032725}{0.18}%
      {GW250727_180329}{0.33}%
      {GW251018_152547}{0.22}%
    }[???]%
  }%
}

\DeclareRobustCommand{\systematicsCINonOverlap}[1]{%
  \reviewed{%
    \IfEqCase{#1}{%
      {GW250207_115645}{0.21}%
      {GW250331_013448}{0.20}%
      {GW250701_231746}{0.51}%
      {GW250711_032725}{0.08}%
      {GW250727_180329}{0.13}%
      {GW251018_152547}{0.23}%
    }[???]%
  }%
}

\DeclareRobustCommand{\gwtcSixMedianMaxJS}{\reviewed{0.01}}
\DeclareRobustCommand{\gwtcSixMedianMaxMedianShift}{\reviewed{0.09}}
\DeclareRobustCommand{\gwtcSixMedianMaxCINonOverlap}{\reviewed{0.07}}
\DeclareRobustCommand{\gwtcSixMaxJSPercentile}{\reviewed{93}}
\DeclareRobustCommand{\gwtcSixMaxMedianShiftPercentile}{\reviewed{97}}
\DeclareRobustCommand{\gwtcSixMaxCINonOverlapPercentile}{\reviewed{95}}
\DeclareRobustCommand{\gwtcSixNumSignificantEvents}{\reviewed{6}}

\definecolor{danger-red}{rgb}{0.8, 0.4, 0.0}
\definecolor{warning-amber}{rgb}{0.9, 0.6, 0.0}
\definecolor{ok-green}{rgb}{0.0, 0.5, 0.5}
\definecolor{note-purple}{rgb}{0.6, 0.6, 0.7}

\newcommand{\fixme}[1]{\textcolor{danger-red}{#1}}

\newcommand{\reviewed}[1]{#1}

\newcommand{\LVKcollaboration}{The LIGO Scientific Collaboration, the Virgo Collaboration, and the KAGRA Collaboration}

\newenvironment{pe_table}{\setlength{\tabcolsep}{3pt}}{}
\newenvironment{wf_sys_table}{\setlength{\tabcolsep}{3pt}}{}
\newenvironment{wct_table}{\setlength{\tabcolsep}{3pt}}{}
\newenvironment{event_table}{\setlength{\tabcolsep}{3pt}}{}
\begin{document}

\title{\gwtc[\thisgwtcversion{}]: Observations Up to the End of the Fourth LIGO-Virgo-KAGRA Observing Run}

\ifprintauthors
\input{source__authorlist}
\collaboration{0}{\LVKcollaboration\\(See the end matter for the full list of authors)}
\else
\collaboration{0}{\LVKcollaboration}
\fi

\correspondingauthor{LSC P\&P Committee, via LVK Publications as proxy}
\email{lvc.publications@ligo.org}

\date[\relax]{Compiled: \today}

\begin{abstract}
Version \thisgwtcversion{} of the \acl{GWTC} (\gwtc[\thisgwtcversion{}]) adds
new candidates detected by the LIGO--Virgo--KAGRA network of observatories through the
\acl{O4c} (\acs{O4c}: \OfourCStartDate{} \OfourCStartTime{} to \OfourCEndDate{}
\OfourCEndTime{} UTC). We find
\ALLABOVEPASTROTHRESHTRIGGERSNOTVETOED{} \acl{CBC} candidates that are
identified by at least one of our search algorithms with a probability of
astrophysical origin $\pastro \geq 0.5$ and that are not vetoed during event
validation.  We also provide detailed source property measurements for 
\ALLBELOWFARTHRESHTRIGGERSNOTVETOED{} candidates that have a \acl{FAR} $ < 1 \,
\mathrm{yr}^{-1}$.  Based on the inferred component masses, all these candidates
are consistent with binary black holes.  Median inferred component
masses in the new candidates range from
\masstwosourcemed{\masstwosourceleastBBH}{}$\Msun$
(\FULLNAME{\masstwosourceleastBBH}{}) to
\massonesourcemed{\massonesourcemostBBH}{}$\Msun$
(\FULLNAME{\massonesourcemostBBH}{}).  
 Out of the new candidates, \NUMSNRGTTWENTY{} binary-black-hole signals have network signal-to-noise ratio exceeding 20. In particular \FULLNAME{\networkoptimalsnrmost}, observed with a signal-to-noise ratio of $\networkmatchedfiltersnrmed{\networkoptimalsnrmost}$, is the second loudest observed signal to date.
Together with 
\NUMGWTCFIVEEVENTSNOTVETOED\ candidates identified up through the second part of the 
fourth observing run, this brings the total number of transients in the 
cumulative \gwtc{} having $\pastro \geq 0.5$ to 
\TOTALEVENTSNOTVETOED, further
expanding the size of the catalog and our view of the gravitational-wave
universe.

\end{abstract}


\acresetall
\acused{Virgo}
\acused{KAGRA}

\section{Introduction}\label{sec:intro}

An ever-increasing population of gravitational-wave (\acsu{GW}) sources in our Universe is now being uncovered by the \acl{LIGO}~\citep[\acsu{LIGO};][]{2015CQGra..32g4001L, 2025PhRvD.111f2002C} and the \ac{Virgo}~\citep{2015CQGra..32b4001A, 2026arXiv260726872V} and \ac{KAGRA}~\citep{2021PTEP.2021eA101A} observatories.
In the past decade, these detectors have made many observations of \acp{BH} and \acp{NS}, with detection of transient \acp{GW} from \aclp{BBH} \citep[\acsp{BBH}; \acused{BBH}][]{2016PhRvL.116f1102A}, \aclp{BNS} \citep[\acsp{BNS}; \acused{BNS}][]{2017PhRvL.119p1101A}, and \aclp{NSBH} \citep[\acsp{NSBH}; \acused{NSBH}][]{2021ApJ...915L...5A} with a significant impact on physics, astrophysics, and cosmology.
The increasing number of detected \ac{GW} candidates has been summarized in the \ac{LVK} Gravitational-Wave Transient Catalogs; \gwtc[1]~\citep{2019PhRvX...9c1040A}, \gwtc[2]~\citep{2021PhRvX..11b1053A, 2024PhRvD.109b2001A}, \gwtc[3]~\citep{2023PhRvX..13d1039A}, \gwtc[4]~\citep{FocusIssueGWTC4}, and \gwtc[5]~\citep{FocusIssueGWTC5}. This work presents the observations and results of version \thisgwtcversion{} (\gwtc[\thisgwtcversion])
and is part of a collection of articles which also includes an
introduction \citep{GWTC:Introduction} and a description of the data-analysis methods~\citep{GWTC:Methods}; we refer readers to these articles for contextual information on the results presented here.

\gwtc[\thisgwtcversion] updates the previous \gwtc[5.0]~\citep{FocusIssueGWTC5} by including the results of searches for \acp{CBC} in data collected through the end of the \ac{O4c}.
While the overall structure and analysis framework of this paper closely follow those used in the previous \gwtc[5.0] paper~\citep{2026arXiv260527225T}, the results presented here include discoveries from the new data-taking period and hence constitute the most comprehensive set of \ac{GW} observations to date.
This period consists of data collected by the three-detector network of \ac{LHO}, \ac{LLO} and \ac{Virgo} between \OfourCStartDate{} \OfourCStartTime{} and \OfourCEndDate{} \OfourCEndTime{} UTC~\citep{OpenData}. 
The KAGRA detector participated in \ac{O4c} as well~\citep{GWTC:Introduction}; however, we do not include this data in the analyses presented in this Letter as it is substantially less sensitive than the data from LHO, LLO, and Virgo.
During the data-taking period, the three (any combination of two) detectors took data of science quality for about \sifmtmonedec{\OfourcDurationHLVFraction} (\sifmtmonedec{\OfourcDurationAnyTwoFraction}) of the time, respectively. More details on the observed data can be found in~\citet{GWTC:Introduction, OpenData,
2026CQGra..43u5030G}.
The work presented here only covers mass ranges where both objects are at least $1\,\Msun$.

We identify \ALLTRIGGERS{} candidates with a \printFAR{2} in at least one of our four search pipelines in \ac{O4c}.
Of these candidates, \ALLOFOURBNOTVETOED{} have a probability of astrophysical \ac{CBC} origin of $\pastro \geq 0.5$ in at least one pipeline, and are not vetoed during event validation~\citep{GWTC:Methods}.
In online, low-latency analyses, there were \NUMPUBLICEVENTS{} candidates
assigned a \printFAR{2} by at least one search pipeline.
Of these candidates, \NUMSIGONLINE{} reached a \printFARper{30} after applying a trials factor to
account for the number of simultaneously observing analyses and were reported as significant detection candidates.  No
confident multimessenger counterparts have been reported for any \ac{O4c} candidates.  
Our offline analyses recover \NUMPUBLICRECOVERED{} of the candidates identified as significant in online searches in the subset of candidates with both $\pastro \geq 0.5$ and \printFAR[\yr^{-1}]{1}. 
We identify \reviewed{3} 
new candidates with $\pastro \geq 0.5$ that are not vetoed and were not part of the \NUMPUBLICEVENTS{} candidates identified online as either significant or of low significance; of these \reviewed{3}
only \reviewed{1} 
event has a \printFAR[\yr^{-1}]{1}.

We analyze in detail the properties of a smaller, higher-purity subset of
\ALLBELOWFARTHRESHTRIGGERSNOTVETOED{} candidates with a \printFAR[\yr^{-1}]{1}. Additionally, we
include the event \FULLNAME{GW250206_212530}{}, an \ac{NSBH} candidate, in this
more detailed analysis. \FULLNAME{GW250206_212530} was reported as a
significant candidate that likely contained a \ac{NS} in low
latency~\citep{2025GCN.39175....1L}, and is recovered offline with a $\pastro \geq 0.5$ but with a \ac{FAR} $> 1 \, \mathrm  {yr}^{-1}$.
We find that all new candidates in \thisgwtc{} with
\printFAR[\yr^{-1}]{1} are entirely consistent with being \acp{BBH}, and we do
not find any new \ac{BNS} candidates in \ac{O4c}. The \acp{BBH}
reported here have properties that span a similar range of values as those
reported in previous \gwtc{}
versions~\citep{2019PhRvX...9c1040A,2021PhRvX..11b1053A,2024PhRvD.109b2001A,2023PhRvX..13d1039A,FocusIssueGWTC4,FocusIssueGWTC5};
however, a number of candidates exhibit new extremes. Among the notable candidates, \FULLNAME{\networkoptimalsnrmost}~\citep{2026PhRvL.137g1401A} was observed with a matched-filter network \ac{SNR} of $\networkmatchedfiltersnrmed{\networkoptimalsnrmost}$, which is the highest in \ac{O4c} and the second highest behind only GW250114\_082203, which had an \ac{SNR} of 76.9~\citep{2025PhRvL.135k1403A,2026arXiv260527225T}. The source of \FULLNAME{\luminositydistanceleast} is also the closest among the new \ac{O4c} candidates, with a luminosity distance of $\luminositydistanceuncert{\luminositydistanceleast}~\mathrm{Gpc}$ (here, and throughout this work, we present the median value and uncertainties based on the symmetric 90\% credible interval). Due to its high \SNR, \FULLNAME{GW250207_115645}{} was used alongside GW250925\_005809 in a demonstration of astrophysical calibration techniques~\citep{2026PhRvL.137g1401A}.

As our catalog grows in parallel with the increasing sensitivity of the \ac{GW} detector network, we detect a larger
number of remarkable candidates and measure their source properties more precisely.
In particular, during \acs{O4b} and \ac{O4c} the three-detector network drastically improved our ability to measure the sky location of sources.
For example, \FULLNAME{\skyarealeast} is the best localized \ac{GW} source observed to date, with a 90\% credible area of \skyarea{\skyarealeast}~$\mathrm{deg}^2$.
Several \ac{BBH} sources reported here have a well-measured effective inspiral spin $\chieff$ that deviates from zero with high probability. Here, $\chieff$ is a
measure of the total spin angular momentum aligned with the orbital angular
momentum \citep[see][for a definition]{GWTC:Introduction}. These include \FULLNAME{GW250701_231746}{}, \FULLNAME{GW250912_064008}{}, and \FULLNAME{GW250927_152448}{} with $\chieff = \chieffuncert{GW250701_231746}$, $\chieff = \chieffuncert{GW250912_064008}$, and $\chieff = \chieffuncert{GW250927_152448}$, respectively.

The remainder of this article is structured as follows: 
in Section~\ref{sec:candidates}, we present the new candidates identified by search pipelines and discuss similarities and differences with the set identified by low-latency analyses; 
in Section~\ref{sec:source-properties}, for a high-purity subset of these candidates, we present measurements of the inferred astrophysical source properties and discuss the impact of systematic differences between waveform models; 
finally, in Section~\ref{sec:conclusion} we summarize the results and discuss future prospects for \ac{GW} astronomy. As appendices, we provide additional details of search results for \ac{O4c} candidates in Appendix~\ref{sec:additionalsearchresults} and a list of \ac{O4c} candidates for which a glitch mitigation process was applied in Appendix~\ref{sec:eventglitchmitigation}.

\section{Candidate list}\label{sec:candidates}

Search pipelines operate in two different modes: online (low latency) and
offline. Online searches analyze data in near real time as they are collected.
The rapid identification of candidate astrophysical transients in low latency
enables public alerts and facilitates searches for multimessenger counterparts \citep{2019ApJ...875..161A,2023PhRvX..13d1039A,GWTC:Methods}.
Offline searches can be run at a higher latency using data that have undergone
final calibration~\citep{2026arXiv260719273V}, and benefit from additional noise
subtraction~\citep{2020PhRvD.101d2003V,2025CQGra..42h5016S} and the identification of
transient noise artifacts, known as \emph{glitches} \citep{2018RSPTA.37670286N,2023CQGra..40f5004G,2025CQGra..42h5016S,2026CQGra..43u5030G}, often based on detector-monitor channel
information~\citep{Essick:2020qpo,2021CQGra..38n5001N,2024arXiv241204638H}. Additionally, online
searches may be subject to occasional data dropout due to network instability
or computing outages, while offline searches have access to the complete
dataset. Together with other methodological differences, these factors generally make offline searches more sensitive than their
online counterparts, which leads to differences between the final candidate
list and the initial online results. The majority of low-\ac{FAR} online
candidates (e.g., with a \printFAR[\yr^{-1}]{1}) are expected to remain
significant in offline searches, but candidates that were initially identified
with a higher \ac{FAR} can change in significance when later re-evaluated.

In this paper, we describe the offline search results in \ac{O4c} data from
four search pipelines:
\CWBBBH~\citep{2005PhRvD..72l2002K,2008CQGra..25k4029K,2016PhRvD..93d2004K,2025PhRvD.111b3054M},
\GSTLAL~\citep{2017PhRvD..95d2001M,2019arXiv190108580S,2023PhRvD.108d3004T,2024PhRvD.109d4066S,2025arXiv250606497J},
\MBTA~\citep{2025CQGra..42j5009A}, and
\PYCBC~\citep{2014PhRvD..90h2004D,2016CQGra..33u5004U,2017ApJ...849..118N}. Each
of these pipelines also searched for \ac{GW} transients in low
latency~\citep{2012ApJ...748..136C,2016CQGra..33q5012A,2018PhRvD..98b4050N}, as
did the \AFRAME~\citep{aframe-methods,marx2025machine,Marx:2025ioo} and \SPIIR pipelines~\citep{2022PhRvD.105b4023C}; the
online candidates are discussed more in Section~\ref{subsec:onlinesearches}.
The \CWBBBH pipeline is a minimally modeled search that coherently analyzes the
data from the network to identify transient signals, while \GSTLAL, \MBTA,
\PYCBC, and \SPIIR use matched filtering to correlate the data with \ac{CBC}
waveform templates. \AFRAME is a machine-learning detection pipeline based on a residual convolutional neural network. Additional differences are detailed in~\cite{GWTC:Methods}.

\subsection{Search results}\label{subsec:searches}

While there are many potential sources of transient \acp{GW}, all of the high-significance candidates identified to date by the \ac{LVK} analyses are consistent with being \acp{CBC}~\citep{2017PhRvD..95d2003A,2019PhRvD.100b4017A,2021PhRvD.104l2004A,2025PhRvD.112j2005A,FocusIssueGWTC4,FocusIssueGWTC5}.
We therefore limit the \gwtc[\thisgwtcversion{}] candidate list to search results for
potential \acp{BBH}, \acp{NSBH}, and \acp{BNS}. Following
\gwtc[5.0]~\citep{FocusIssueGWTC5}, we down-select candidates found by at least one
pipeline based on the probability of astrophysical origin \pastro and \ac{FAR}, which is a
measure of the detection significance defined by the estimated rate of
non-astrophysical (noise) events found by a pipeline with a rank at least as
high as the candidate.  Both \pastro and
\ac{FAR} depend on the specific noise background seen by each pipeline, and also
incorporate assumptions on the (absolute or relative) astrophysical rates of
signals for different binary sources. The \pastro calculation also depends on
the sensitivity of the searches to \ac{CBC} signals, which varies across the
source parameter space. This,
coupled with methodological differences in estimating the noise background, can
lead to significant differences in estimated \ac{FAR} and \pastro across
pipelines.  Such differences are more pronounced for candidates of marginal
significance, as well as those with inferred properties (under the assumption of
astrophysical origin) lying outside the range of previously observed sources~\citep{2023PhRvX..13d1039A, 2026ApJ..1004L..22A}.

Given such systematic variability over pipelines, we separate candidates into
disjoint categories.  First, candidates with both \printFAR[\yr^{-1}]{1} and
\pastro~$\geq 0.5$ in one or more pipelines.
Second, candidates with \pastro $\geq 0.5$ in one or more pipelines but \ac{FAR}
$\geq \qty{1}{\yr^{-1}}$ in all pipelines.  Third, subthreshold candidates with
\pastro $< 0.5$ in all pipelines. Fourth, candidates with a \printFAR[\yr^{-1}]{1} in one or more pipelines and \pastro $< 0.5$ in all pipelines; such candidates are, however, absent in \ac{O4c}. The number of candidates identified over \ac{O4c} in each category is given in Table~\ref{tab:confusion}.

\begingroup
\setlength{\doublerulesep}{0pt}
\begin{deluxetable}{lcccc}
\tablewidth{\linewidth}
\tablecaption{\label{tab:confusion} Classification of the \ALLTRIGGERS{}
\ac{O4c} candidates, all of which have \printFAR{2} in at least one pipeline, as determined by the \ac{FAR} and \pastro{} values estimated by different pipelines. The number of candidates with \printFAR[\yr^{-1}]{1} in at least one pipeline and \pastro $\geq 0.5$ in at least one pipeline refers to events that are not vetoed.}
\tablehead{
\colhead{} &
\colhead{\shortstack{\pastro{} $\geq 0.5$ \\ ($\geq$1 pipeline)}} &
&
\colhead{\shortstack{\pastro{} $< 0.5$ \\ (all pipelines)}}
&
}
\startdata
\hline
\shortstack[l]{\printFAR[\yr^{-1}]{1} \\ ($\geq$1 pipeline)} & \ALLSIGNIFICANTTRIGGERSNOTVETOED{} && \CONFUSIONFARONLY{} & \\
\shortstack[l]{\ac{FAR} $\geq \qty{1}{\yr^{-1}}$ \\ (all pipelines)} & \CONFUSIONPASTROONLY{} && \CONFUSIONNEITHER{}&
\enddata
\end{deluxetable}
\endgroup

All candidates identified in \ac{GW} data by the search pipelines are named with a \emph{GW}
prefix~\citep{GWTC:Introduction}.  Those \ac{GW} candidates found
in \ac{O4c} with a \printFAR[\yr^{-1}]{1} in at least one pipeline, and for which \pastro $\geq 0.5$, can be found
in Table~\ref{tab:events} alongside their \ac{FAR}, \ac{SNR}, and \pastro.
Their individual detector \acp{SNR} are reported in Table~\ref{tab:snr_events}
of Appendix~\ref{sec:additionalsearchresults}. We carry out event validation
for this higher-purity subset of candidates~\citep{GWTC:Methods}, and for those
that pass validation we estimate their source properties, which we report in
Section~\ref{sec:source-properties}.  In \ac{O4c}, in this higher-purity subset, only \FULLNAME{GW250210_123213}{} fails event validation (as detailed in Section~\ref{subsec:newcandidates}). Of the \ALLBELOWFARTHRESHTRIGGERSNOTVETOED{} candidates that were not vetoed, \NUMTRIPLESNOTVETOED{} are found in periods when all three detectors ({HLV}) were operating, \NUMDOUBLESNOTVETOED{} during any two-detector combination ({HL}, {HV}, or {LV}), and \NUMSINGLESNOTVETOED{} are single-detector ({L}).  In addition, we list all other
candidates assigned \pastro $\geq 0.5$ by at least one pipeline in
Table~\ref{tab:marginal-events}, and discuss the remaining subthreshold
candidates in Section~\ref{subsec:subthreshcandidates}.

\subsubsection{Online candidates}\label{subsec:onlinesearches}
As mentioned above, in \ac{O4c} six pipelines conducted online searches for \acp{CBC}. These searches distributed Notices via
\acl{GCN}~\citep[\acsu{GCN};][]{gcn} and \scimma{}~\citep{scimma} for \NUMPUBLICEVENTS{}
\ac{GW} candidates with a \printFAR{2}. Of these, 
\reviewed{73} 
passed a stricter threshold of \printFARper{30} after applying a trials factor
to account for the number of simultaneous searches~\citep{OPA}; these
candidates were reported as high-significance candidates. There were also
\reviewed{4}
candidates that were reported as high-significance candidates due to
being observed in coincidence with external triggers.
The high-significance
candidates underwent human vetting~\citep{OPA, 2025CQGra..42h5016S,
2026CQGra..43u5030G}, and additional information was disseminated via \ac{GCN}
Circulars. These alerts facilitated rapid searches for potential
electromagnetic counterparts to transient \acp{GW}.

The online searches run in near real time and are only able to use data
collected up to the current time. Data quality can vary suddenly and noise
transients in the detectors can be mistakenly identified as astrophysical in
origin. Of the \NUMSIGONLINE{} high-significance candidates identified in low
latency, \RETRACTIONS{} were later retracted. Of these \RETRACTIONS{}
retractions, 6 were due to triggers from early-warning search
pipelines~\citep{2020ApJ...905L..25S,2025CQGra..42j5009A,2020ApJ...902L..29N,2022ApJ...927L...9K}
that did not have corresponding triggers in the full-bandwidth searches.
Of the three remaining retracted candidates, two were found to be significant
by only one pipeline.  The final retracted candidate was a
low-significance candidate found in coincidence with a gamma-ray burst
trigger that was later determined to be spurious~\citep{2025GCN.41124....1L}.
None of the \RETRACTIONS{} retracted online candidates were recovered with a
\printFAR{2} in the offline searches.

\begin{event_table}
  \startlongtable

\end{event_table}

Out of the high-significance online candidates that were not retracted, \NUMPUBLICNOTRECOVERED{} were identified with a \ac{FAR} $\geq 1~\mathrm{yr}^{-1}$ in the offline search:
\begin{itemize}
    \item Candidates with $\pastro \geq 0.5$, shown in Table~\ref{tab:marginal-events}, are probably of astrophysical origin: \SNAME{GW250206_212530}{} and \SNAME{GW250802_202512}{}, reported as \FULLNAME{GW250206_212530}{} and \FULLNAME{GW250802_202512}{}. \FULLNAME{GW250206_212530}{} is the only candidate with \ac{FAR} $\geq 1~\mathrm{yr}^{-1}$ for which we report detailed source properties (Table~\ref{tab:sourceproperties}), and is discussed more below.

    \item Candidates with $\pastro < 0.5$: S250223dk, reported as GW250223\_120115, was a low-significance candidate found only by \GSTLAL and in coincidence with a sub-threshold gamma-ray burst trigger~\citep{2025GCN.39443....1L}. It was found in low latency with a \ac{FAR} of 1 per $\qty{19}{\hour}$, and was not found offline with a \printFAR{2}.
    \item Candidates with a \ac{FAR} $\geq \qty{2}{\day^{-1}}$ and hence not included in this catalog: S250814bg, S250818k, and S251112cm. The first, S250814bg, was a non-significant candidate found by \GSTLAL and in coincidence with a GRB~\citep{2025GCN.41364....1L}. S250818k was a low-significance candidate whose sky localization overlapped an optical counterpart~\citep{2025GCN.41437....1L}. S251112cm was a significant subsolar-mass candidate~\citep{2025GCN.42650....1L}, no candidates with a \ac{FAR} $\geq \qty{2}{\day^{-1}}$ were found by the offline search at the time of this candidate. However, the search spaces used to produce the candidates reported here do not extend to the subsolar-mass regime~\citep[Figure 2]{GWTC:Methods}; results from searches that focus on the subsolar-mass regime will be reported elsewhere.
\end{itemize}

\FULLNAME{GW250206_212530} was detected by the \PYCBC online analysis as a significant {HL} coincident candidate with a \ac{FAR} of \qty{4.0e-2}{\yr^{-1}}~\citep{2025GCN.39175....1L}. Assuming an astrophysical origin of the candidate, the estimated source component masses were consistent with the presence of at least one \ac{NS}~\citep{2025GCN.39178....1L}. However, only the \MBTA pipeline recovered this candidate offline with both \printFAR{2} and $\pastro \geq 0.5$~(see Table~\ref{tab:marginal-events}), and with a \ac{FAR} that does not pass the significance threshold of \printFAR[\yr^{-1}]{1}. \PYCBC could not search the \ac{LHO} data containing the candidate because the available contiguous data segment after applying offline Category 1 (CAT1) data-quality vetoes is only \qty{525}{\second} long, below the pipeline's minimum requirement of \qty{528}{\second}~\citep{GWTC:Methods}. \PYCBC thus recovered \FULLNAME{GW250206_212530} offline as an {L}-only candidate with a \ac{FAR} $> \qty{2}{\day^{-1}}$.

Finally, \NUMSIGOFFLINELOWSIGONLINE{} events identified offline with \printFAR[\yr^{-1}]{1} and \pastro{} $\geq 0.5$ were identified as low-significance candidates in low latency:
\begin{itemize}
    \item \SNAME{GW250208_112702}{}, reported as \FULLNAME{GW250208_112702}{}.
    \item \SNAME{GW250304_014131}{}, reported as \FULLNAME{GW250304_014131}{}.
    \item \SNAME{GW250327_015331}{}, reported as \FULLNAME{GW250327_015331}{}.
    \item \SNAME{GW250717_090104}{}, reported as \FULLNAME{GW250717_090104}{}.
\end{itemize}

\subsubsection{New offline candidates}\label{subsec:newcandidates}
There are \NEWEVENTS{} candidates identified with \pastro{} $\geq 0.5$ by at least
one pipeline in the offline search that were not identified in low latency and not previously
shared via \ac{GCN} or \scimma{} Notices, or via \ac{GCN} Circulars. These new
candidates are indicated in bold in Tables~\ref{tab:events}
and~\ref{tab:marginal-events}.

Two have \printFAR[\yr^{-1}]{1} and are listed in
Table~\ref{tab:events}: \FULLNAME{GW250210_123213}{} and
\FULLNAME{GW250213_151127}{}.
However, \FULLNAME{GW250210_123213}{} was flagged, and subsequently vetoed, during event validation because its time overlapped a loud glitch in \ac{LHO}.
Tests of nonstationary noise \citep{2020CQGra..37u5014M} and residual power in the strain data that assume a \ac{GW} origin of the transient \citep{2023CQGra..40c5008V,2025CQGra..42h5016S, 2026JPhCS3177a2067A,2026CQGra..43u5030G} did not support an astrophysical origin for the candidate. Additional studies found that the glitch was not entirely removed by \GSTLAL's strain-data gating~\citep{GWTC:Methods} and suggest that the glitch was the cause of the candidate trigger. The other candidate, \FULLNAME{GW250213_151127}{}, has a moderate \ac{SNR} ($\sim 10$) and
was associated with coincident triggers from multiple detectors. 

The remaining two new candidates
are of marginal significance (\ac{FAR} $\geq \qty{1}{\yr^{-1}}$) and are listed in
Table~\ref{tab:marginal-events}. \FULLNAME{GW250810_091103}{} was found with a
high \ac{SNR} ($\sim 23$) only in \ac{Virgo}, while \FULLNAME{GW250816_090243}{}
was found with an \ac{SNR} $\sim 8$ and only in \ac{LLO}.

\begin{event_table}
  \startlongtable

\end{event_table}

\subsubsection{Pipeline consistency}\label{subsec:pipelineconsistency}

\begin{figure}
    \centering
    \includegraphics[width=0.5\textwidth]{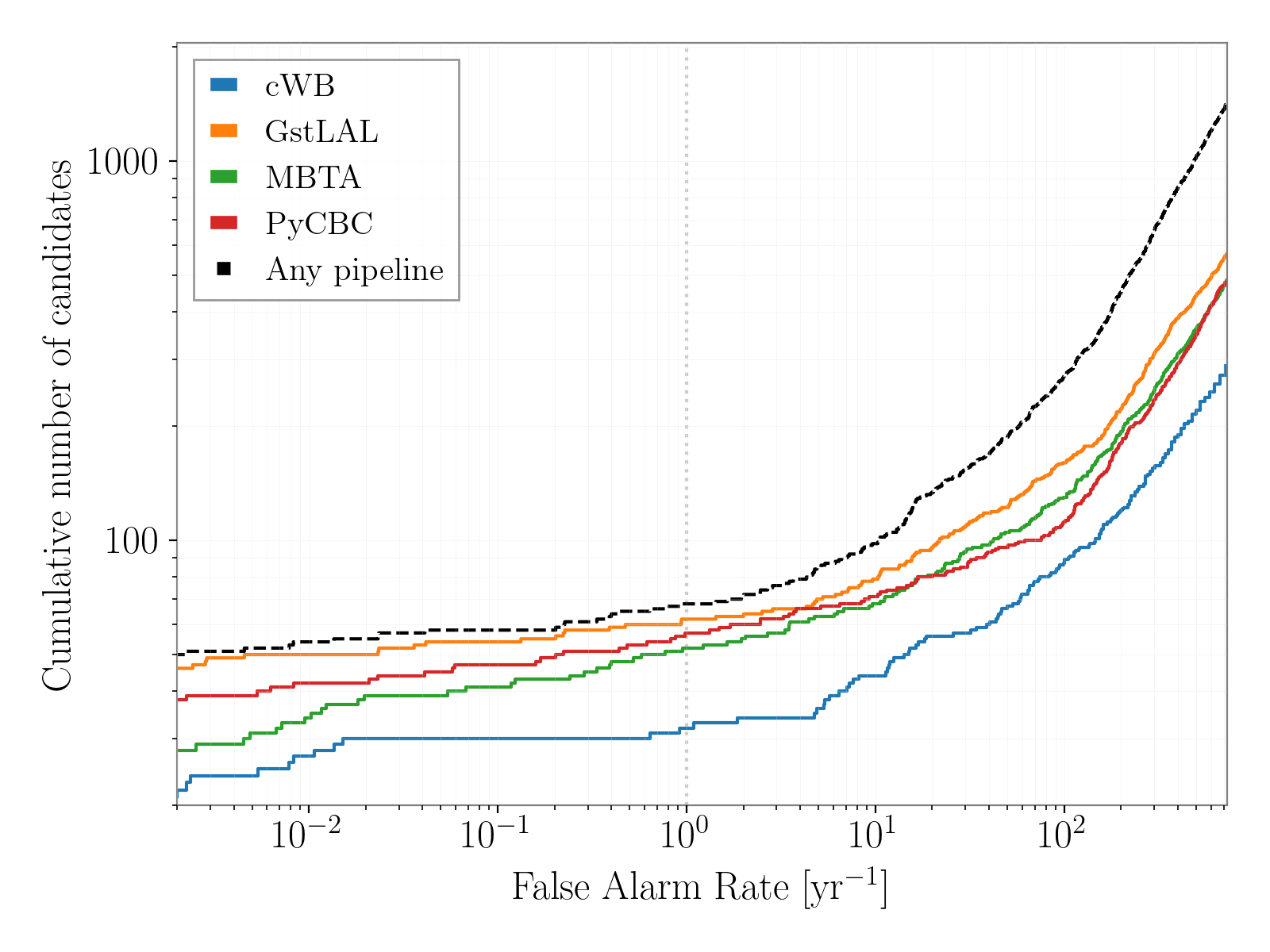}
    \caption{\label{fig:candidates_vs_far}
      Cumulative number of \ac{O4c} candidates identified by each search
      pipeline as a function of \ac{FAR}, for \CWBBBH, \GSTLAL, \MBTA,
      \PYCBC, and the union of all pipelines, restricted to \ac{FAR} $\geq 2 \times 10^{-3} \,\mathrm{yr}^{-1}$ (estimates for some pipelines are affected by lack of precision below this limit). For each pipeline, the curve shows the number of candidates
      with a \ac{FAR} less than or equal to the value on the horizontal
      axis. The \ac{FAR} threshold used for the high-purity subset of
      candidates is shown in gray.} \end{figure}

The search algorithms, methods, and configurations used differ between the search
pipelines~\citep{GWTC:Methods}, which causes them to have different responses to
both noise and astrophysical transients. As a result, we expect candidate lists
to differ between pipelines. Figure~\ref{fig:candidates_vs_far} summarizes such differences for the \ac{O4c} overall search results, showing the cumulative number of
candidates identified by each pipeline as a function of \ac{FAR}. The three matched-filter pipelines recover
moderately different numbers of candidates at low \ac{FAR}, reflecting their
differing sensitivities (as discussed later in Section~\ref{subsec:searchsensitivity}).  At high \ac{FAR} the counts for these pipelines converge, as expected where candidates are dominated by noise.
The \CWBBBH analysis recovers systematically fewer
candidates than the matched-filter pipelines at any given \ac{FAR}, a
consequence of both its lower sensitivity to the population of \ac{CBC} signals and
its shorter livetime~\citep{GWTC:Methods}. Taking the union of the candidates identified by each pipeline, shown by the black
dashed curve, yields only a marginal increase in the number of candidates at
low \ac{FAR}, whereas the increase is more pronounced at high \ac{FAR}. This
implies that the pipelines recover a common set of significant candidates,
but largely independent sets of noise candidates. This behavior is consistent with previous catalogues~\citep{2019PhRvX...9c1040A,2021PhRvX..11b1053A,2024PhRvD.109b2001A,2023PhRvX..13d1039A,2026ApJ..1004L..22A,2026arXiv260527225T}.

Not all of the \ALLABOVEPASTROTHRESHTRIGGERS{} candidates with \pastro $\geq 0.5$ (one of which is vetoed)
were observed with \pastro $\geq 0.5$ by all pipelines.
There is less disagreement between pipelines for
high-\ac{SNR} candidates. Lower-\ac{SNR} candidates, however, may be identified
by only a subset of pipelines. Some candidates are observed in only one
detector, which increases the uncertainty in significance estimation and can
lead to additional disagreement across pipelines in both the estimated \ac{FAR}
and \pastro{}.
Of these \ALLABOVEPASTROTHRESHTRIGGERS{}  candidates,
\NUMCWB{} were found by \CWBBBH, \NUMGSTLAL{} were found by \GSTLAL, \NUMMBTA{} were
found by \MBTA, and \NUMPYCBC{} were found by \PYCBC. Only \ALLPIPES{} of these
candidates were found by all pipelines, while \ALLCBCPIPES{} were found by all
matched filter-based pipelines, \THREEPIPES{} by three or more pipelines, and
\TWOPIPES{} by two or more pipelines. Of the \ALLABOVEPASTROTHRESHTRIGGERS{}
candidates for which \pastro $\geq 0.5$ in any pipeline, several meet this
criterion in only a single pipeline; all of these single pipeline
events that are not vetoed are of marginal significance and are listed
in Table~\ref{tab:marginal-events}:

\begin{itemize}
    \item The \CWBBBH pipeline found \NUMUNIQUECWBEVENTS{} unique candidates.

	\item The \GSTLAL pipeline found \NUMUNIQUEGSTLALEVENTS{} unique
                candidates.

    \item The \MBTA pipeline found \NUMUNIQUEMBTAEVENTS{} unique candidates.

	\item The \PYCBC pipeline found \NUMUNIQUEPYCBCEVENTS{} unique
                candidates.%

\end{itemize}

\subsubsection{Subthreshold candidates}\label{subsec:subthreshcandidates}
We have highlighted \ALLABOVEPASTROTHRESHTRIGGERSNOTVETOED{} \ac{GW} candidates in
\ac{O4c} with \pastro $\geq 0.5$ and that are not vetoed, as listed in Tables \ref{tab:events} and \ref{tab:marginal-events}. These
candidates are a subset of the \ac{O4c} candidates in \gwtc[\thisgwtcversion],
which is comprised of \ALLTRIGGERS{} triggers and includes one vetoed candidate.  The remaining
\ALLSUBTHRESHTRIGGERS{} subthreshold candidates in \ac{O4c} have a \printFAR{2}
and \pastro $< 0.5$. These candidates are made publicly available at
\acl{GWOSC}~\citep[\acsu{GWOSC};][]{OpenData} for completeness, but the possibility that these are of instrumental origin has not been examined on an event-by-event basis.
Following the formalism outlined in \citet{2023PhRvX..13d1039A, GWTC:Methods}, we also estimate the number of astrophysical signals among the set of
\ALLSUBTHRESHTRIGGERS{} subthreshold candidates. Using the \pastro values in each pipeline and their relative sensitivities to simulated signals, as described below, we expect approximately \ALLPIPESEXPREALINSUBTHRESH{} true signals among the subthreshold candidates in total. This implies that the purity of this sample is expected to be low: \ALLPIPESSUBTHRESHOLDPURITY{} when considering all
of the subthreshold candidates.
By contrast, the same calculation applied to
the \ALLABOVEPASTROTHRESHTRIGGERSNOTVETOED{} candidates with \pastro $\geq 0.5$ yields a
purity of \ALLPIPESPURITYABOVETHRESH{}, i.e.\ we expect
$\sim\ALLPIPESFALSEALARMPERCENTABOVETHRESH{}\%$ of that sample to be of
terrestrial origin. Rigorous methods to determine the
purity of the combined results of several search pipelines in the high-purity
limit remain an area of active development~\citep{2023PhRvD.108h3043B,2026PASP..138a4503T,2026arXiv260707272M,2026arXiv260935049M}.  Therefore, we report an optimistic (pessimistic) estimate of the purity
of the \ALLBELOWFARTHRESHTRIGGERSNOTVETOED{} candidates with
\printFAR[\yr^{-1}]{1} and \pastro $\geq 0.5$, obtained by taking the highest
(lowest) \pastro for each candidate: \ALLPIPESPURITYSIGNIFICANTUPPER{}
(\ALLPIPESPURITYSIGNIFICANTLOWER{}). For a given candidate, a pipeline's
\pastro is only considered if it passes both the \ac{FAR} and \pastro
threshold.

\subsection{Search sensitivity}\label{subsec:searchsensitivity}
Here we describe the estimated sensitivity of each search pipeline, calculated by
adding simulated \ac{CBC} signals to the data and running search pipelines to
recover them.  These simulated signals are referred to as
\textit{injections}.  We parameterize the sensitivity of the searches
via the estimated time--volume product or hypervolume \VT~\citep{GWTC:Introduction}.  As discussed further in
\citet{GWTC:Methods}, the number of astrophysical signals, $\hat{N}$, that a
pipeline is expected to detect can be estimated as
\begin{equation}
\hat{N} = \langle VT \rangle \mathcal{R} \, ,
\end{equation}
where $\mathcal{R}$ is the volumetric rate of mergers per unit (source-frame)
time.  To estimate \VT for each pipeline, we simulate a
distribution of signals that approximates the detected population of \acp{BBH},
\acp{NSBH} and \acp{BNS}~\citep{2025PhRvD.112j2001E}. To estimate the
overall catalog sensitivity, each pipeline analyzes the same set of simulated
signals: the injections are added into the collected data, and we record how
many are recovered significantly.

\begin{figure*}
    \centering
    \includegraphics[width=\textwidth,height=0.8\textheight,keepaspectratio]{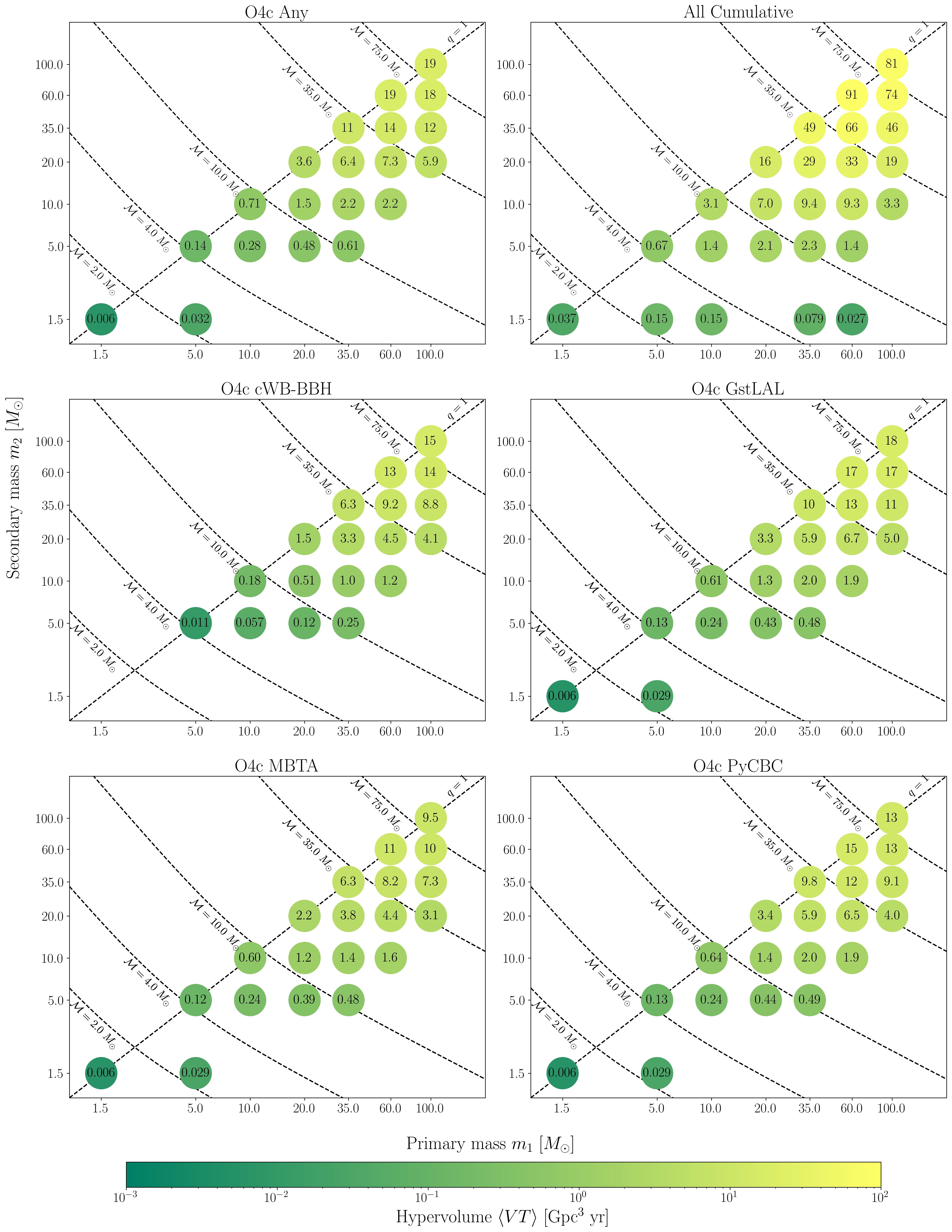}
    \caption{\label{fig:search-sensitivity}
      The sensitive hypervolume \VT for searches of O4c data applying a
      significance threshold \printFAR[\yr^{-1}]{1}, evaluated at points in
      component mass space and excluding estimates that have an uncertainty larger than 25\%.
      The \textit{O4c Any} results come from calculating the \VT for injections
      found by at least one search pipeline, while the \textit{All Cumulative} results refer to the \VT accumulated across all observing runs to date by applying an alternative threshold \ac{SNR} $> 10$ on the phase-maximized network \ac{SNR} for the semi-analytic injections in \ac{O1} and \ac{O2}.
      The color of each circle corresponds to the \VT value.
      The plotted points correspond to the central points of log-normal distributions with widths 0.1 in logarithmic mass.}
\end{figure*}

As in \citet{2023PhRvX..13d1039A}, several combinations of masses are used to assess
our sensitivity to \ac{BBH}, \ac{NSBH}, and \ac{BNS} systems.  We thus estimate
\VT at a set of fiducial points in the component mass space:
\begin{itemize}
	\item \Acp{BH} at $35 \Msun$. These correspond to GW150914-like
		systems~\citep{2016PhRvL.116x1102A, 2024PhRvD.109b2001A}.
		This is also approximately where we see a feature in the \ac{BH}
		mass spectrum~\citep{GWTC:AstroDist}.

	\item \acp{BH} at  $5 \Msun$, $10 \Msun$, $20 \Msun$, $60 \Msun$, and
		$100 \Msun$. These lie within the range of previously detected
                \ac{BH} masses~\citep{2026arXiv260527225T}.

	\item \acp{NS} at $1.5 \Msun$, which is consistent with the
		distribution of known \ac{NS}
                masses~\citep{2016arXiv160501665A,2018MNRAS.478.1377A,2016ARA&A..54..401O,2019ApJ...876...18F,2021ApJ...921L..25L,2023PhRvX..13a1048A,2026arXiv260903157D}.
\end{itemize}
For each given point, injections are weighted~\citep{2025PhRvD.112j2001E} so that they follow a log-normal
distribution about the central mass with a width of 0.1 in logarithmic space,
truncated over the secondary mass to exclude values above the primary mass.
Figure~\ref{fig:search-sensitivity} shows the resulting variation in the \ac{O4c}
\VT across the component mass parameter space for each search,
imposing a detection threshold of \printFAR[\yr^{-1}]{1}. 

Similar to \gwtc[5.0]~\citep{2026ApJ..1004L..22A} and previous catalogs, the results at the
top-left panel of Figure~\ref{fig:search-sensitivity}, labeled as \emph{O4c Any},
represent our overall sensitivity for the latest observing run (\ac{O4c}) to
\acp{CBC} in the specified region. Additionally, at the top-right panel we
include the sensitivity estimates accumulated across {all} the observing
runs to date, labeled as \emph{All Cumulative}.  These cumulative estimates combine two different detection criteria depending on the
observing run. For the \ac{O3} and the \ac{O4}, an injection is considered found if its minimum
\ac{FAR} across all pipelines is below the threshold. For the \ac{O1} and the \ac{O2},
we instead use sets of semi-analytic injections~\citep{2023PhRvD.108d3011E},
in which an injection is considered found if its phase-maximized network \ac{SNR} is larger than 10.  The sensitivity is
greatest for the \textit{Any} pipeline (the top-left panel) for $100 \Msun + 100 \Msun$ binaries,
though different pipelines are more or less sensitive to different regions of
the binary parameter space. Only sensitivity estimates that have an uncertainty
smaller than 25\% are shown in Figure~\ref{fig:search-sensitivity}.

Compared to
the sensitivity estimates of the previous O4 data~\citep{2026ApJ..1004L..22A}, we find that the sensitivity of \ac{O4c}
is approximately 75\% that of the \ac{O4b}, which can primarily be attributed to having less time where two or more detectors were operating~\citep{GWTC:Introduction}.
The sensitivity of the full \ac{O4} run accounts for
approximately 75\% of the total sensitivity accumulated across all
observing runs.

\section{Source properties}
\label{sec:source-properties}

After identifying \ac{GW} candidates, we coherently analyze the 
data from the network of \ac{GW} detectors to infer the properties of 
the source of each signal~\citep{GWTC:Methods}.
These inferences are in turn used in companion papers to understand the population of compact
objects~\citep{GWTC:AstroDist}, 
measure cosmic expansion history~\citep{GWTC:Cosmology}, 
and as a baseline for analyses that extend beyond our standard assumptions,
such as for tests of general relativity carried out on new candidates from
\ac{O4c}~\citep{GWTC:TGR}.
These downstream analyses set stricter thresholds than used in 
Section \ref{sec:candidates} in order to mitigate the impact of differing methods of 
computing \pastro{} across search pipelines 
and attain a higher-purity subset of candidates.
We generally restrict our estimation of the source properties 
to those that have both $\pastro \geq 0.5$ and \printFAR[\yr^{-1}]{1} in at least one search pipeline. There is no \ac{GW} candidate with a \printFAR[\yr^{-1}]{1} and \pastro $< 0.5$ in all pipelines (see Table~\ref{tab:confusion}). Additionally, we include source property estimates for the \ac{NSBH} candidate, \FULLNAME{GW250206_212530}{}. While we report the source property estimates of \FULLNAME{GW250206_212530}{}, this event is not included in the figures, since inclusion there still requires a \printFAR[\yr^{-1}]{1} threshold.

We use Bayesian parameter estimation in order to infer the posterior probability 
distributions over the source parameters given a segment of data around each candidate.
The posteriors are derived assuming models of \ac{GW} emission and under the 
assumption of stationary, Gaussian noise which is uncorrelated across detectors~\citep[e.g.,][]{2015PhRvD..91d2003V,2016PhRvL.116x1102A,2019PASA...36...10T,2020CQGra..37e5002A,2022RvMP...94b5001C,GWTC:Methods}.
When we identify the presence of transient, non-Gaussian noise around the time of a
candidate, we exclude the affected frequency band or model and coherently remove the noise
transient using the \BAYESWAVE 
algorithm~\citep{2015CQGra..32m5012C,2015PhRvD..91h4034L,2021PhRvD.103d4006C,2022PhRvD.106d2006H,2024PhRvD.109f4040G,2021PhRvD.103d4013C}.
We discuss these cases further in Appendix~\ref{sec:eventglitchmitigation}.

Our default priors are chosen to be sufficiently wide to
cover the region of the parameter space where the posteriors have support~\citep{GWTC:Methods}.
Specifically, they are uniform in (redshifted) component masses, uniform in spin magnitudes, 
isotropic in spin orientations, isotropic in binary orientation, uniform in merger time and
coalescence phase, isotropic in sky location, and our distance prior corresponds to a 
uniform merger rate in comoving volume and time.
Our inferences are given in terms of samples from the posteriors, from which we 
derive point estimates and uncertainties for the binary parameters 
(in the form of median values and 90\% credible intervals) after marginalizing over the 
remaining parameters.
In addition to the default prior, we also
reweight the inferred posterior distribution of our \ac{BBH} candidates 
using a specific population-informed prior~\citep[default strongly-parameterised models, Table 1 of][]{GWTC:AstroDist}, 
and show these population-informed 
measurements in Figure~\ref{fig:1dplot}.

We assume quasi-circular orbits for all candidates. For \ac{BBH} candidates, we carry out inference using
multiple waveform models that all incorporate the effects of higher-order multipolar emission
and spin precession. We also use three independent sampling codes, \BILBY~\citep{2019ApJS..241...27A, 2020MNRAS.499.3295R}, \RIFT~\citep{2015PhRvD..92b3002P,2017PhRvD..96j4041L,2019PhRvD..99h4026W}, and \DINGO~\citep{2020PhRvD.102j4057G,2021PhRvL.127x1103D,2023PhRvL.130q1403D}.
Details of the waveform models and sampling algorithms are given in~\citet{GWTC:Methods}.
For each \ac{BBH} candidate, we use the 
\IMRPhenomXPHMST{}~\citep{2021PhRvD.103j4056P,2025PhRvD.111j4019C} and
\IMRPhenomXPNR{}~\citep{2026PhRvD.113h4055H} waveform models together with the \BILBY sampler, and the
\SEOBNRFIVEPHM{}~\citep{2023PhRvD.108l4035P,2023PhRvD.108l4037R,2026PhRvD.113d4049E} waveform model with the \BILBY and \RIFT samplers, and \DINGO where applicable.
Many \ac{BBH} candidates lie within the parameter-space coverage of the surrogate 
model~\SURSEVENDQFOUR{}~\citep{2019PhRvR...1c3015V} 
which is built on numerical-relativity simulations of \ac{BBH} coalescences,
and in these cases we additionally use \SURSEVENDQFOUR{} for parameter
estimation with \BILBY.

For the \ac{NSBH} candidate, we again use the \ac{BBH} waveform model \IMRPhenomXPHMST{}~\citep{2021PhRvD.103j4056P,2025PhRvD.111j4019C} with the \BILBY sampler and the multibanded likelihood~\citep{2021PhRvD.104d4062M} to reduce the computational cost. Additionally, we analyze the \ac{NSBH} candidate with three frequency-domain waveform models that include tidal effects with the \BILBY sampler and multibanded likelihood. The \IMRPhenomNSBH{}~\citep{2020PhRvD.101l4059T} and \SEOBNRFOURNRtidalTWONSBH{}~\citep{2020PhRvD.102d3023M} models are two inspiral-merger-ringdown waveform models for \acp{NSBH} with aligned spins that include tidal corrections to the phase and a model for the tidal disruption of the neutron star; \IMRPhenomXPNRTidalTHREE{}~\citep{2021PhRvD.103j4056P,2024PhRvD.109b4062A} is a waveform model that describes the inspiral of \acp{BNS} and includes dynamical tides associated with the fundamental mode of the neutron star. All three models are tuned to numerical relativity simulations. For more details on the models see~\citet{GWTC:Methods}. For the \IMRPhenomXPNRTidalTHREE{} waveform model, we carried out inference once with our regular spin prior and once with a low-spin prior.

As an illustrative result, we report our posterior samples in tables or figures based on the \IMRPhenomXPHMST{} waveform model unless otherwise specified. Values reported in the text are from the same model. Additionally, throughout the text we make statements about which sources are likely to have the largest or smallest source properties, e.g., in Section~\ref{subsec:Masses} we identify one candidate whose source probably has the highest chirp mass $\mchirp$ in \ac{O4c}.
These statements are determined by sampling the marginal posterior distributions and recording which sources have the largest or smallest value in each iteration. We compute the {\acl{JSD}~\citep[\acs{JSD};][]{1991ITIT...37..145L}} between the posterior and prior distributions and use it as a gate to exclude uninformative marginal posteriors. 
More details on where analyses with different waveform models differ significantly are provided in Section~\ref{subsec:waveform-consistency}.

Our key results for the \ac{O4c} candidates passing our selection criteria with a \printFAR[\yr^{-1}]{1} are summarized in Table~\ref{tab:sourceproperties} and shown
in Figures~\ref{fig:1dplot}, \ref{fig:m1sourcem2source}, and~\ref{fig:logmcchieffpost}. The \acp{SNR} in Table~\ref{tab:sourceproperties} are generally consistent with those in Table~\ref{tab:events}, however \FULLNAME{GW250207_115645}{} is a notable outlier. The difference in \ac{SNR} for this candidate is due to parameter-estimation pipelines using data from all three detectors while search pipelines exclude data from \ac{LHO}, because it was not yet in observing mode despite being in a low-noise operational state~\citep{2026PhRvL.137g1401A}. Our default priors~\citep{GWTC:Methods} are uniform in the most commonly used source parameters, and by choice are not informed by previous population inferences from past observations.
Further details on population-informed priors are discussed in~\citet{GWTC:AstroDist}.
Throughout this Letter, we refer to the default-prior configuration as the main results to present in the tables and figures for the following reasons.
First, in general posteriors produced by the uniform priors can be easily reweighted, which allows for follow-up analyses using different population models without rerunning the full Bayesian inference.
Second, the population-informed priors can systematically bias the inference for outlying events, which may originate from undiscovered subpopulations.
Third, the previous catalogs used the default priors consistently~\citep{2023PhRvX..13d1039A, 2026ApJ..1004L..22A}, which allows us to compare source properties across different catalogs.

\begin{pe_table}
  \startlongtable
  
\end{pe_table}

Highlights from the new candidates in \gwtc[\thisgwtcversion{}] include:
\begin{itemize}
\item The source of \FULLNAME{GW250211_022546}{} is a \ac{BBH} coalescence that shows evidence of spin-induced precession with $\chip = \chipuncert{GW250211_022546}$ (Figure~\ref{fig:chi_p_spin_pos}). It has a well constrained primary spin (Figure~\ref{fig:lcomp_spin_pos}) and $\chieff = \chieffuncert{GW250211_022546}$ (Figure~\ref{fig:logmcchieffpost}).

\item \FULLNAME{GW250701_231746} is a single-detector candidate whose source is a precessing \ac{BBH} coalescence with unequal masses. The primary is at least three times as massive as the secondary (Figure~\ref{fig:m1sourcem2source}). Different waveform models estimate different values of $\chip$~(Section~\ref{subsec:waveform-consistency}), however the models all agree the source is precessing despite these systematics (Figure~\ref{fig:wf_systematics}).

\item \FULLNAME{GW250725_040944}{} is a well localized candidate whose source is an unequal mass \ac{BBH} coalescence. The primary is at least twice as massive as the secondary (Figure~\ref{fig:m1sourcem2source}), and the source was localized to a 90\% credible area of \skyarea{GW250725_040944}~$\mathrm{deg}^2$.

\item \FULLNAME{\skyarealeast} is the most precisely localized \ac{GW} source to
date~\citep{2026arXiv260527225T}, with a 90\% credible area of \skyarea{\skyarealeast}~$\mathrm{deg}^2$.

\end{itemize}

In Sections~\ref{subsec:Masses}--\ref{subsec:Localization} we give further details of our inferences on masses, spins,
and locations of the sources for our higher-purity candidates from \ac{O4c}, highlighting
sources that lie at the extremes of the parameter space. Like GWTC-5.0, our waveform analyses neglect matter effects.
No new \ac{BNS} or \ac{NSBH} candidates in \ac{O4c} meet the offline significance threshold of \printFAR[\yr^{-1}]{1};
however, we examine the possible \ac{NS} nature of \FULLNAME{GW250206_212530} in Section~\ref{subsec:Masses}.
In Section~\ref{subsec:Multimodality} we discuss the subset of candidates which display multiple modes in their inferred source parameters.
This multimodality complicates the interpretation of sources
where it is present~\citep{2023PhRvX..13d1039A}, 
and it is not usually possible to isolate the probable reason for multiple modes. 
Systematic uncertainties in our modeling affect our parameter inference for some candidates.
In Section~\ref{subsec:waveform-consistency} we discuss these cases in greater detail, 
and present an analysis of the consistency between model-based and minimally 
modeled waveform reconstructions for a number of candidates.

\subsection{Masses}
\label{subsec:Masses}

The masses of a compact binary source of \acp{GW} are often the most well-constrained 
parameters as they are the primary determinant of the phase evolution of the 
signal~\citep{GWTC:Introduction, GWTC:Methods}.  
The component masses are of particular interest since they indicate whether the compact 
objects are likely to be \acp{BH} or \acp{NS}; 
however, combinations of the two masses such as the chirp mass 
$\mchirp$ or total mass $\Mtot$ are often more precisely measured than the individual 
masses~\citep[e.g.,][]{GWTC:Introduction}. 
For example, the chirp mass is the dominant parameter controlling the rate of binary inspiral, 
and so it is measured well in lower-mass systems where many cycles of inspiral can be observed~\citep{1988ESASP.283..121K,1993PhRvD..47.2198F,1993PhRvL..70.2984C,1994PhRvD..49.2658C}.
Meanwhile, the mass ratio $\mratio \equiv \masstwo / \massone \leq 1$ is generally less 
well measured~\citep{1993PhRvL..70.2984C,1994PhRvD..49.2658C,1995PhRvD..52..848P}. 

The detectors measure the redshifted masses $(1+z)m_i$, where $z$ is the source
redshift~\citep{1987GReGr..19.1163K}. To recover the source-frame masses, we combine the measured
redshifted masses with the inferred luminosity distance using an assumed cosmology~\citep{2016A&A...594A..13P}.
Due to the uncertainties in our estimation of the luminosity distance, source-frame
mass parameters are generally less well constrained than their redshifted values.
We report source-frame mass values, using the default priors as described above.
Figure~\ref{fig:1dplot} shows the marginalized one-dimensional posteriors for the chirp mass $\Mc$ 
and mass ratio $q$ of each of the \ac{O4c} candidates analyzed here.
Figure~\ref{fig:m1sourcem2source} shows the marginalized two-dimensional posteriors for the individual
component masses, $\massone$ and $\masstwo$, as well as for the total mass $\Mtot$ and mass ratio $\massratio$.
Similarly, Figure~\ref{fig:logmcchieffpost} shows the marginalized two-dimensional posteriors in $\Mc$ and 
effective inspiral spin $\chieff$, described in Section~\ref{subsec:spins}.
These inferred source-mass distributions for our newly added candidates span a wide range of total masses.

We use the inferred component masses to classify the probable nature of the binary components.
For example, if one component has a mass above the maximum possible mass of a \ac{NS},
we infer it to be a \ac{BH}, even in the absence of other constraints on the presence of 
matter in the binary.
Overall, we find that of the new candidates in \thisgwtc{} with an offline \printFAR[\yr^{-1}]{1}, all are consistent with being a \ac{BBH}, and we do not identify any new significant \ac{BNS} or \ac{NSBH} candidates in \ac{O4c}.

However, \FULLNAME{GW250206_212530} was identified as a significant online candidate likely to contain at least one \ac{NS}, as discussed in Section~\ref{subsec:onlinesearches}. We therefore also report its source properties under the assumption that it is of astrophysical origin.
The source of \FULLNAME{GW250206_212530} has a primary mass with significant posterior support within the lower-mass gap, $m_1 = \massonesourceuncert{GW250206_212530}\,\Msun$, similar to \FULLNAME{GW230529_181500}~\citep{2024ApJ...970L..34A}. Assuming that \FULLNAME{GW250206_212530} is of astrophysical origin, we follow the analysis of \FULLNAME{GW230529_181500} to assess whether the primary is consistent with a \ac{NS}~\citep{2020ApJ...904...80E,2020ApJ...896L..44A}. We use posterior samples for the binary parameters obtained with the \IMRPhenomXPHMST{} waveform model, which includes higher-order multipolar emission and spin precession but neglects matter effects~\citep{GWTC:Methods}. To classify the primary as \ac{NS} or \ac{BH} we compare its mass with the maximum \ac{NS} mass that an equation of state (EoS) can sustain, marginalizing over uncertainties in the EoS using posterior samples from~\citet{2020PhRvD.101l3007L}.
We find a probability of $P(\mathrm{NS}) \sim 10\%$ for the primary to be consistent with a \ac{NS} (using default priors), although this probability can change by at least a factor of a few under different population assumptions informed by fits to the rest of the observed catalog~\citep{2024ApJ...970L..34A,MaliEssick2026}.

\begin{figure*}
    \centering
    \includegraphics[width=\textwidth]{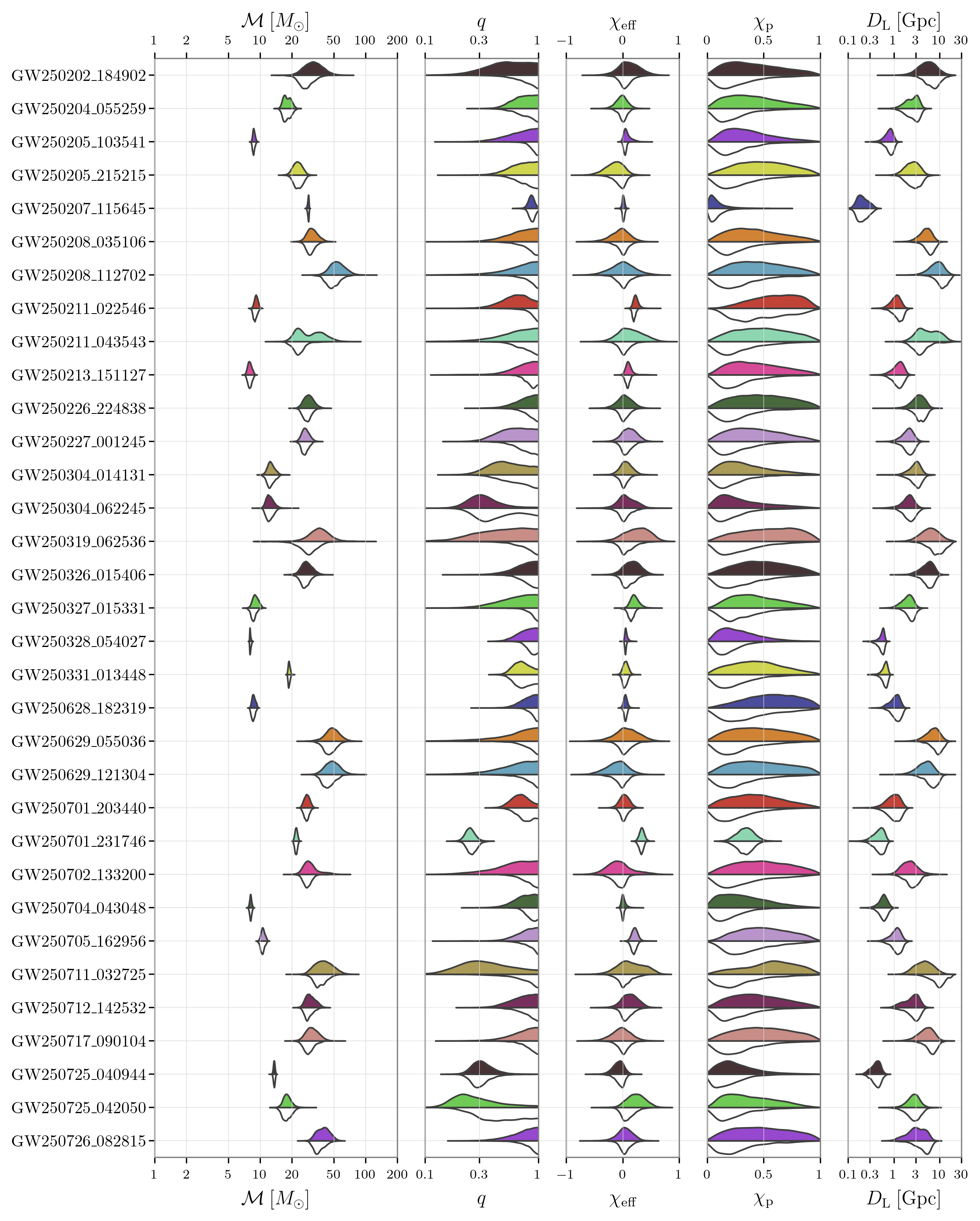}
\end{figure*}

\begin{figure*}
\centering
\includegraphics[width=\textwidth]{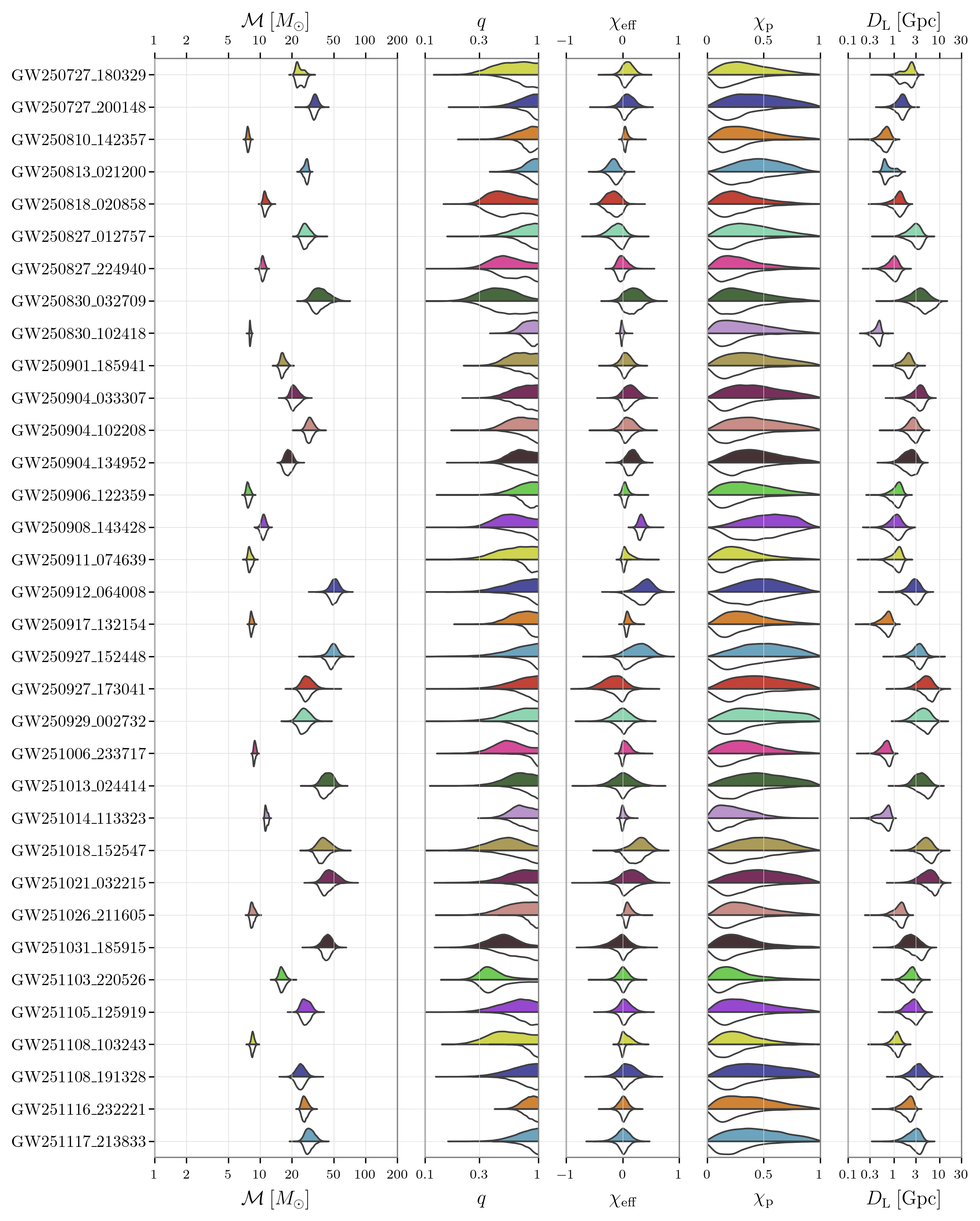}
    \caption{\label{fig:1dplot} The marginal probability distributions for the
source frame chirp mass $\Mc$, mass ratio $\mratio$, effective inspiral spin
$\chieff$, effective precession spin $\chip$, and luminosity distance $\DL$ for
\ac{O4c} candidates with a \printFAR[\yr^{-1}]{1}. 
The height of each region is proportional to the marginal posterior probability at that value for
each candidate. In addition to the upper colored region of each posterior distribution derived from the default prior~\citep{GWTC:Methods}, we also
reweight the inferred posterior distribution of our \ac{BBH} candidates 
using a population-informed prior~\citep[default strongly-parameterised models, Table 1 of][]{GWTC:AstroDist}, 
and show these population-informed 
measurements in the lower unfilled region.} \end{figure*}

\begin{figure*}
    \centering
    \includegraphics[width=0.8\textwidth]{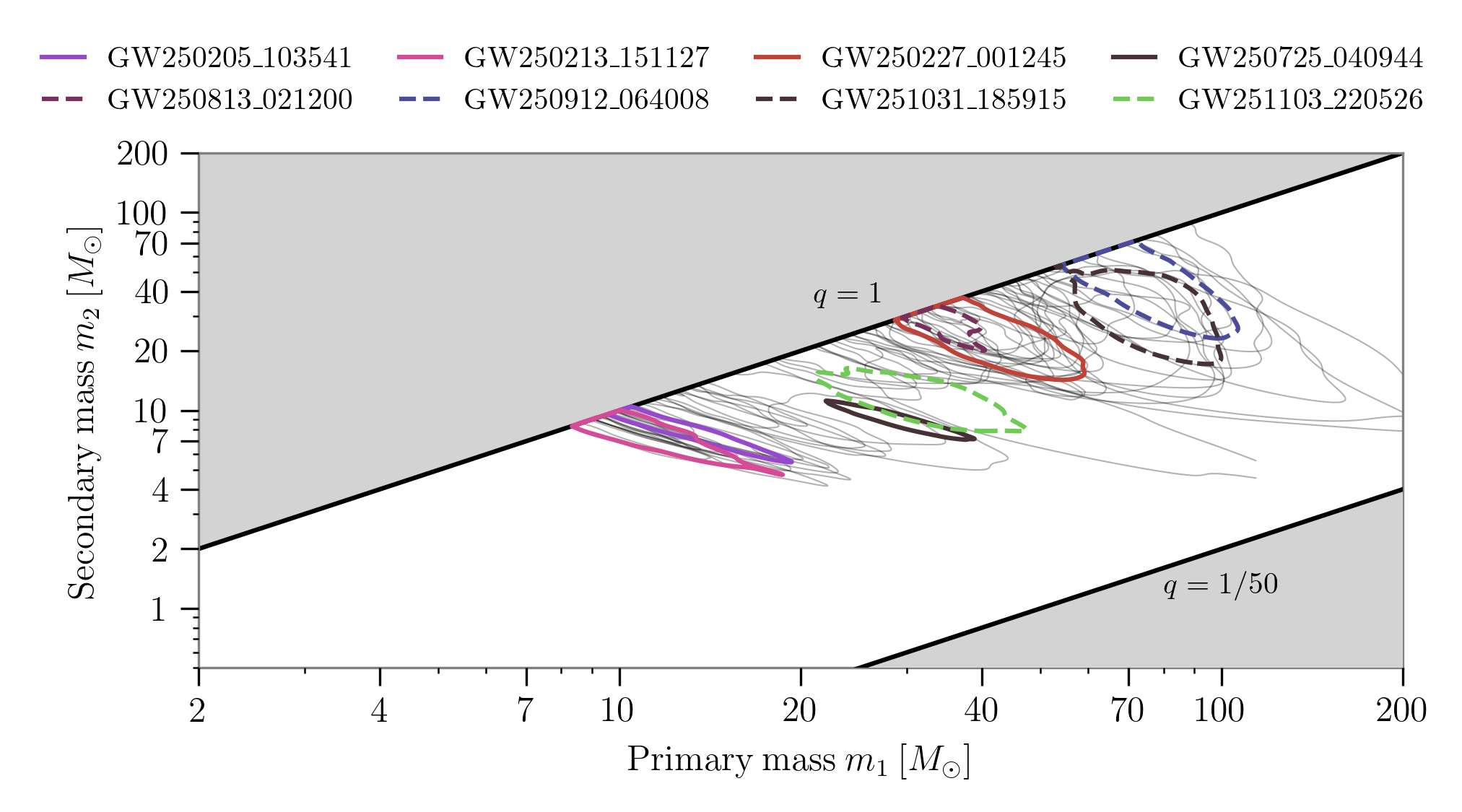} \\
    \includegraphics[width=0.8\textwidth]{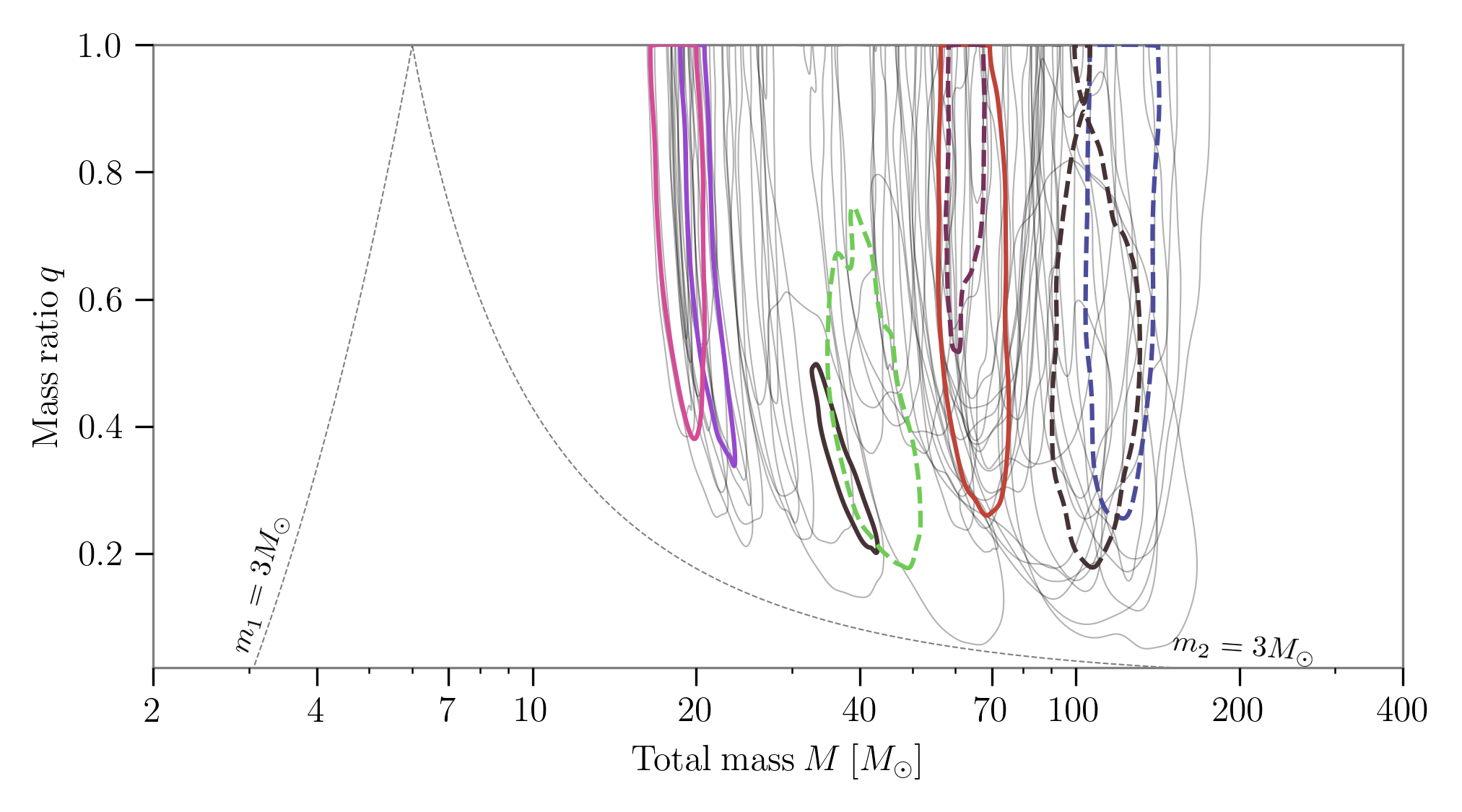}
    \caption{\label{fig:m1sourcem2source} 
    Credible-region contours for the \ac{O4c} candidates with a \printFAR[\yr^{-1}]{1}, using the default prior. \emph{Top}: Credible-region contours
    for the inferred source primary and secondary component masses $\massone$ and
$\masstwo$. The upper shaded region denotes the area excluded by the convention
$\massone \geq \masstwo$. The lower shaded region denotes the most-extreme mass-ratio
prior used by parameter-estimation analyses.
    \emph{Bottom: } Credible-region contours for the inferred source total mass
    $\Mtot$ and mass ratio $\mratio$.
    Each contour indicates the 90\% credible region for a given candidate.
    We use colors to highlight candidates: \FULLNAME{GW250205_103541}{}, \FULLNAME{GW250213_151127}{}, \FULLNAME{GW250227_001245}{}, \FULLNAME{GW250725_040944}{}, \FULLNAME{GW250813_021200}{}, \FULLNAME{GW250912_064008}{}, \FULLNAME{GW251031_185915}{}, and \FULLNAME{GW251103_220526}{}.
}
\end{figure*}

\begin{figure*}
    \centering
    \includegraphics[width=0.8\textwidth]{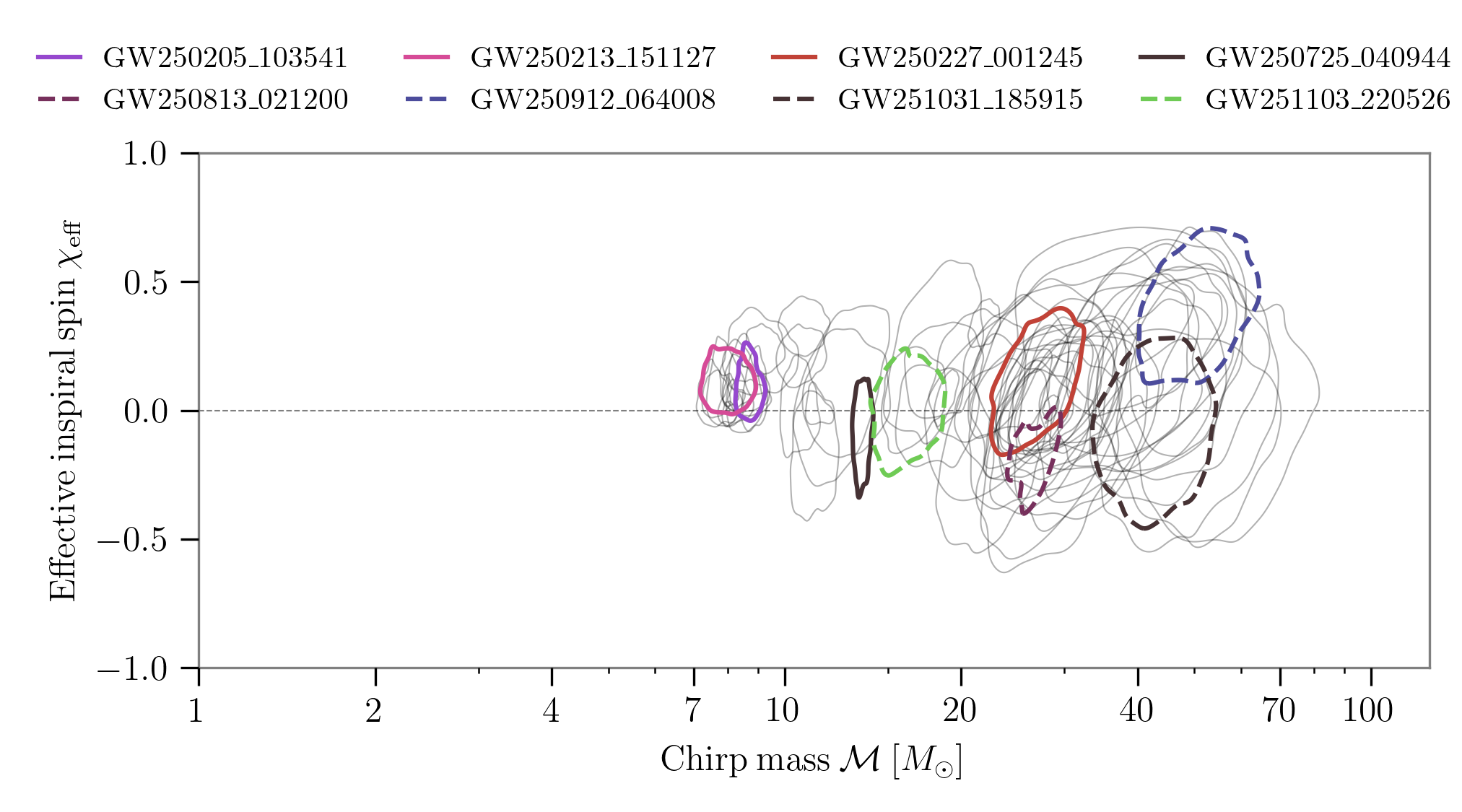}
    \caption{
    \label{fig:logmcchieffpost} 
    Credible-region contours in the source chirp
mass $\Mc$ and effective inspiral spin $\chieff$ plane for the \ac{O4c} candidates
with a \printFAR[\yr^{-1}]{1}, using the default prior. Each contour indicates the $90\%$
credible region for a given candidate. We use colors to highlight candidates: \FULLNAME{GW250205_103541}{}, \FULLNAME{GW250213_151127}{}, \FULLNAME{GW250227_001245}{}, \FULLNAME{GW250725_040944}{}, \FULLNAME{GW250813_021200}{}, \FULLNAME{GW250912_064008}{}, \FULLNAME{GW251031_185915}{}, and \FULLNAME{GW251103_220526}{}.}
\end{figure*}

For lower mass systems, the chirp mass is the best-measured mass parameter,
while for the most massive systems the total mass plays an important role~\citep{2015PhRvL.115n1101V,2015PhRvD..92b2002G,2016MNRAS.457.4499H}.
Since the chirp mass is lower for asymmetric binaries at a fixed total mass,
the systems with the largest and smallest chirp masses do not necessarily
correspond to the most and least massive binaries.  Nevertheless, we find that
the source binaries of \FULLNAME{\totalmasssourcemost}{} and
\FULLNAME{\totalmasssourceleastBBH}{} lie at the extremes for both mass
parameters. 

\FULLNAME{\chirpmasssourcemost}{} probably has the largest chirp mass of the
candidates we analyze, with $\Mc = 
\chirpmasssourceuncert{\chirpmasssourcemost}\,\Msun$, as well as the largest
total mass with $\Mtot = \totalmasssourceuncert{\totalmasssourcemost}\,\Msun$ as highlighted in Figures~\ref{fig:m1sourcem2source} and \ref{fig:logmcchieffpost}.
Despite the large mass of the source associated with \FULLNAME{\totalmasssourcemost} ($\Mtot = \totalmasssourceuncert{\totalmasssourcemost}\,\Msun$),
it is still less massive than the candidate with the most massive source
in \ac{O4}, GW231123\_135430, with $\Mtot =
{236}^{+29}_{-48}~\Msun$~\citep{2025ApJ...993L..25A}.
\FULLNAME{\totalmasssourcemostBBH}{} is also one of eight signals that have
sources with remnant mass $\Mf \geq 100\,\Msun$ with a probability of more than
50\%, and may thus potentially be intermediate-mass \acp{BH}; the other seven are
\FULLNAME{GW250629_055036}{}, \FULLNAME{GW250629_121304}{},
\FULLNAME{GW250711_032725}{}, \FULLNAME{GW250912_064008}{},
\FULLNAME{GW250927_152448}{}, \FULLNAME{GW251021_032215}{}, and
\FULLNAME{GW251031_185915}{}.

 The source of \FULLNAME{\chirpmasssourceleastBBH}{} probably has the smallest chirp mass, $\Mc =
\chirpmasssourceuncert{\chirpmasssourceleastBBH}\,\Msun$, as well as the
smallest total mass with $\Mtot =
\totalmasssourceuncert{\totalmasssourceleastBBH}\,\Msun$. 
The individual components of our \ac{BBH}s span masses between
$\masstwosourceuncert{\masstwosourceleastBBH}\,\Msun$ and
$\massonesourceuncert{\massonesourcemostBBH}\,\Msun$, with primary masses ranging
from $\massonesourceuncert{\massonesourceleastBBH}\,\Msun$ for \FULLNAME{\massonesourceleastBBH}{}
to $\massonesourceuncert{\massonesourcemostBBH}\,\Msun$ for 
\FULLNAME{\massonesourcemostBBH}{}, and
secondary masses ranging from $\masstwosourceuncert{\masstwosourceleastBBH}\,\Msun$ to
$\masstwosourceuncert{\masstwosourcemostBBH}\,\Msun$ for \FULLNAME{\masstwosourceleastBBH}{} and 
\FULLNAME{\masstwosourcemostBBH}{}, respectively.
The \ac{BBH} mass distribution inferred using all the candidates in \gwtc[\thisgwtcversion{}] is discussed in depth in~\cite{GWTC:AstroDist}. 

The sources of several candidates have notable posterior support for unequal masses relative to our default prior.
\FULLNAME{GW250701_231746}{} has the most
support with a mass ratio of $q = \massratiouncert{GW250701_231746}$. 
In addition, \FULLNAME{GW250725_040944}{} has a mass ratio of $q = \massratiouncert{GW250725_040944}$. Along with these two candidates highlighted in Figures~\ref{fig:m1sourcem2source} and \ref{fig:logmcchieffpost}, other unequal-mass systems include \FULLNAME{GW250304_062245}{}, \FULLNAME{GW251031_185915}{}, and \FULLNAME{GW251103_220526}{}. 
Of the events in \ac{O4c}, \FULLNAME{GW250701_231746}{} and \FULLNAME{GW250725_040944}{} have the narrowest mass ratio posteriors. With a 90\% credible interval width of about \reviewed{0.08}, the former has the tightest mass ratio measurement of all \ac{BBH} candidates in \gwtc[\thisgwtcversion{}]~\citep{2019PhRvX...9c1040A, 2021PhRvX..11b1053A, 2023PhRvX..13d1039A, 2026ApJ..1004L..22A, 2026arXiv260527225T}.

\subsection{Spins}
\label{subsec:spins}

Compared to the masses, spins generally have a weaker impact on the \ac{GW}
emission and are more difficult to measure from
observations~\citep{1995PhRvD..52..848P,2013PhRvD..87b4035B,2020PhRvR...2d3096P,2015ApJ...798L..17C,2014PhRvL.112y1101V,2016ApJ...825..116F,2017PhRvD..95f4053V,2016PhRvX...6d1015A,2021PDU....3100791G,Green:2020ptm,Hoy:2024wkc}.
The component spins of compact binaries, $\vecspinone$ and $\vecspintwo$, are typically poorly constrained since
the leading-order spin contribution to the \ac{GW} signal is determined by
mass-weighted combinations of the
components~\citep{2001PhRvD..64l4013D,2014LRR....17....2B,2016PhRvD..93h4042P,2018PhRvD..98h3007N,2020ApJ...899L..17Z}.
Here, we focus on two mass-weighted spin parameters: the effective
inspiral spin $\chieff$ and
the effective precession spin $\chip$~\citep{GWTC:Introduction}.

The effective inspiral spin $\chieff$~\citep{2011PhRvL.106x1101A,2010PhRvD..82f4016S} is a mass-weighted combination of the components of the spin aligned with the Newtonian orbital angular momentum.
It appears in the leading-order spin term due to spin-orbit coupling at 1.5 post-Newtonian order,
and is approximately conserved throughout the inspiral~\citep{2008PhRvD..78d4021R}. 
Positive and negative
$\chieff$ indicate that there is net spin aligned or anti-aligned,
respectively, with the orbital angular momentum.

The effective precession spin $\chip$~\citep{2015PhRvD..91b4043S}
measures the mass-weighted in-plane spin component that contributes to spin
precession~\citep{1994PhRvD..49.6274A,1995PhRvD..52..821K}.
It is bounded between 0 and 1, with $\chip = 0$
indicating no spin precession.
This parameter is typically weakly constrained~\citep{2017PhRvD..95f4053V,2020PhRvR...2d3096P,Green:2020ptm,Krishnendu:2021cyi}, and inferences on
$\chip$ are often dominated by the prior~\citep{2019PhRvX...9c1040A,2026arXiv260527225T}.

The spin orientations $\spintilt{i}$ of a binary are of particular interest for the insight
they provide into its evolutionary history~\citep{2017CQGra..34cLT01V,2017ApJ...840L..24F,2017MNRAS.471.2801S,2017PhRvD..96b3012T,2019PhRvD..99h4026W,2021ApJ...910..152Z}. 
Compact binaries form via a myriad of theorized
channels, but can be broadly classified as either dynamically assembled or
formed via isolated binary evolution. 
Roughly speaking, in dynamically formed binaries the spins are expected to be 
isotropically oriented, while binaries formed in isolation are expected to have
spins preferentially aligned with the orbital axis.
Significant support for large $\chip$ or negative $\chieff$ is therefore more
consistent with dynamically formed binaries than those formed in isolation.
Further discussion of the connection between spin orientations and compact binary
formation channels is given in~\citet{GWTC:AstroDist}.

For most significant \ac{O4c} candidates, the sources' inferred spins are consistent with $\chieff=0$, 
as seen in Figures~\ref{fig:1dplot} and \ref{fig:logmcchieffpost}.
However, some candidates have sources with $\chieff \geq 0$ with greater than 90\% probability. The candidates with the highest and second highest $\chieff$ values are most probably \FULLNAME{\chieffmostBBH}{} with $\chieff = \chieffpreferreduncert{\chieffmostBBH}$ and \FULLNAME{\chieffmostsecondBBH}{} with $\chieff = \chieffpreferreduncert{\chieffmostsecondBBH}$, respectively. Other candidates with sources that have $\chieff \geq 0$ include \FULLNAME{GW250701_231746}{}, \FULLNAME{GW250705_162956}{}, and \FULLNAME{GW250908_143428}{} with $\chieff = \chieffpreferreduncert{GW250701_231746}$, $ \chieff = \chieffpreferreduncert{GW250705_162956}$, and $\chieff = \chieffpreferreduncert{GW250908_143428}$, respectively.
We find fewer candidates for which 
$\chieff < 0$ with greater than $90\%$ probability: \FULLNAME{GW250813_021200}{} and \FULLNAME{GW250818_020858}{}, whose sources have $\chieff = \chieffpreferreduncert{GW250813_021200}$ and  $\chieff = \chieffpreferreduncert{GW250818_020858}$, respectively.

\begin{figure}
    \centering
    \includegraphics[width=0.5\textwidth]{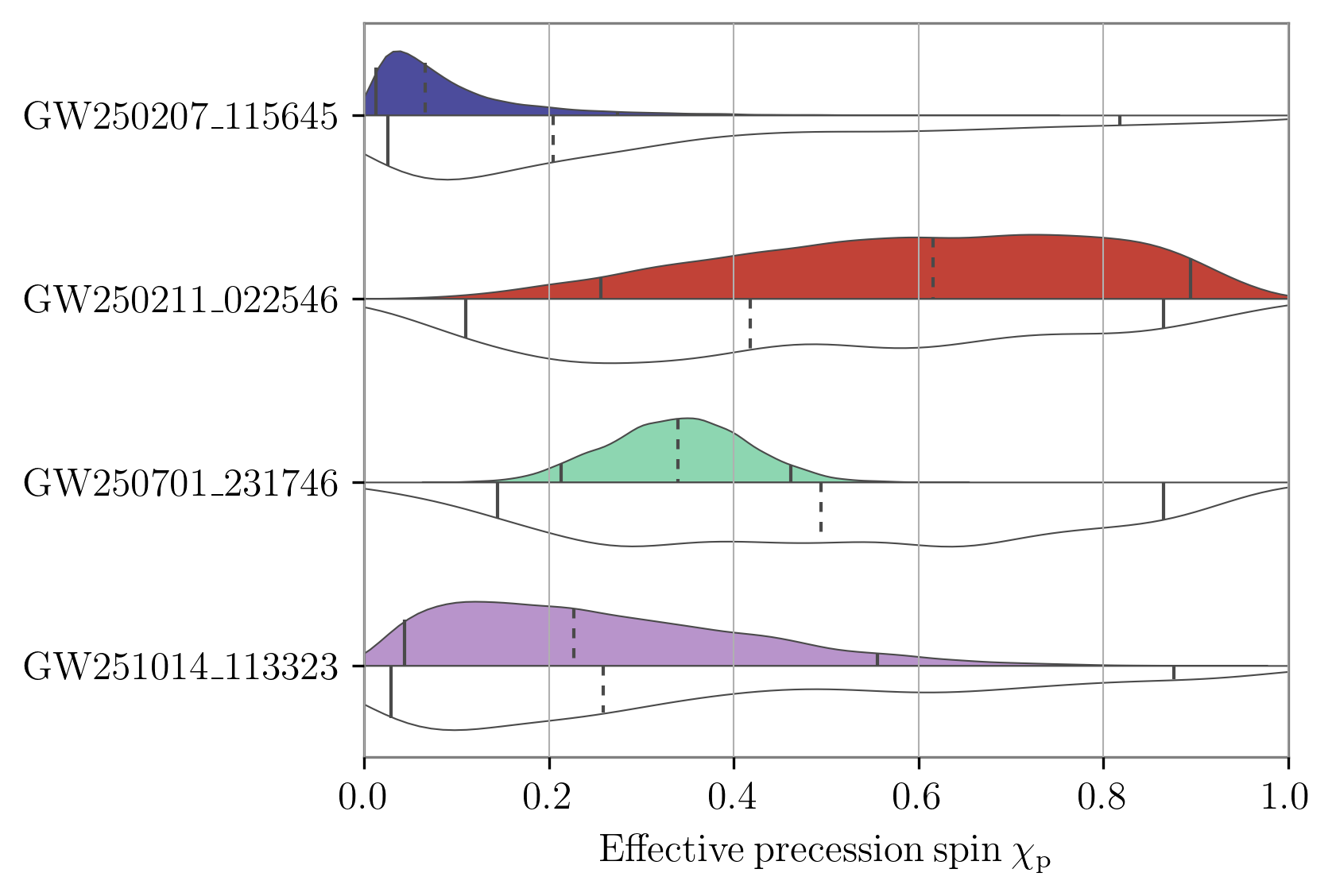}
    \caption{\label{fig:chi_p_spin_pos}
      Posterior (upper, coloured); and the effective prior (lower, white) probability distributions for the dimensionless effective precession spin $\chip$
      for candidates \FULLNAME{GW250207_115645}{}, \FULLNAME{GW250211_022546}{}, \FULLNAME{GW250701_231746}, and \FULLNAME{GW251014_113323}.
      Vertical lines mark the median (dashed) and symmetric $90\%$ credible interval (solid) for the distributions.
      These candidates are those with the greatest values of \ac{JSD} between the posterior distribution and the effective prior over $\chip$, out of the new candidates presented here.
    }
\end{figure}

Figure~\ref{fig:chi_p_spin_pos} shows the $\chip$ posterior probability
distribution compared to the prior distribution after conditioning on the
$\chieff$ measurement~\citep{2019PhRvX...9c1040A}, for a selection of
candidates. The $\chip$ posterior would be the same as the conditioned prior if no information about the in-plane spin components was extractable from the signal; the selected candidates show the greatest values of \ac{JSD}~\citep[][]{1991ITIT...37..145L} between these two distributions. For most of the
candidates, the $\chip$ posteriors are broad and uninformative. The two events
whose sources most probably have the highest $\chip$ values are
\FULLNAME{\chipmostBBH}{} and \FULLNAME{\chipmostsecondBBH}{} with values
$\chip=\chipuncert{\chipmostBBH}$ and $\chip=\chipuncert{\chipmostsecondBBH}$,
respectively. 

\begin{figure*}
    \centering
    \includegraphics[width=0.3\textwidth]{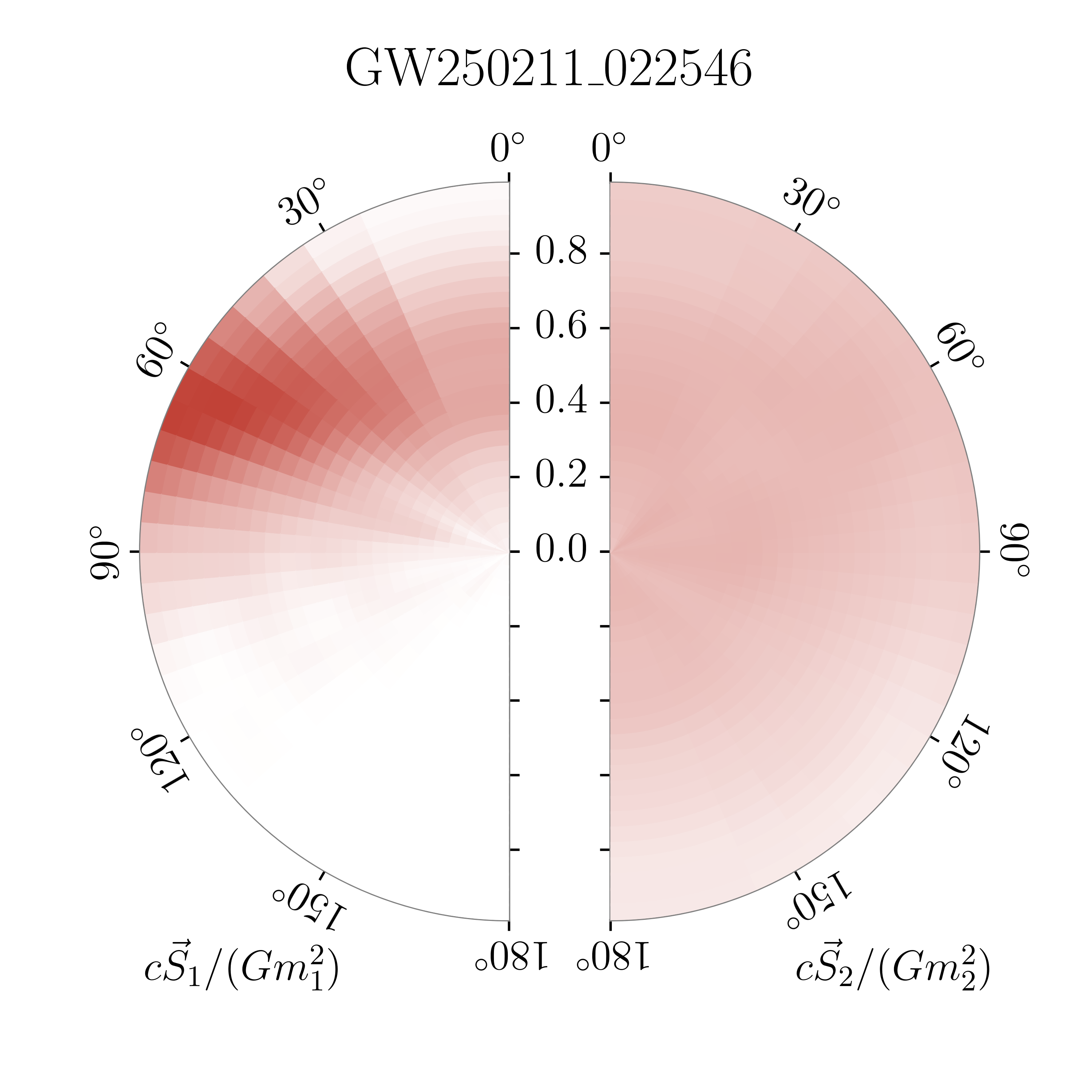}
    \quad
    \includegraphics[width=0.3\textwidth]{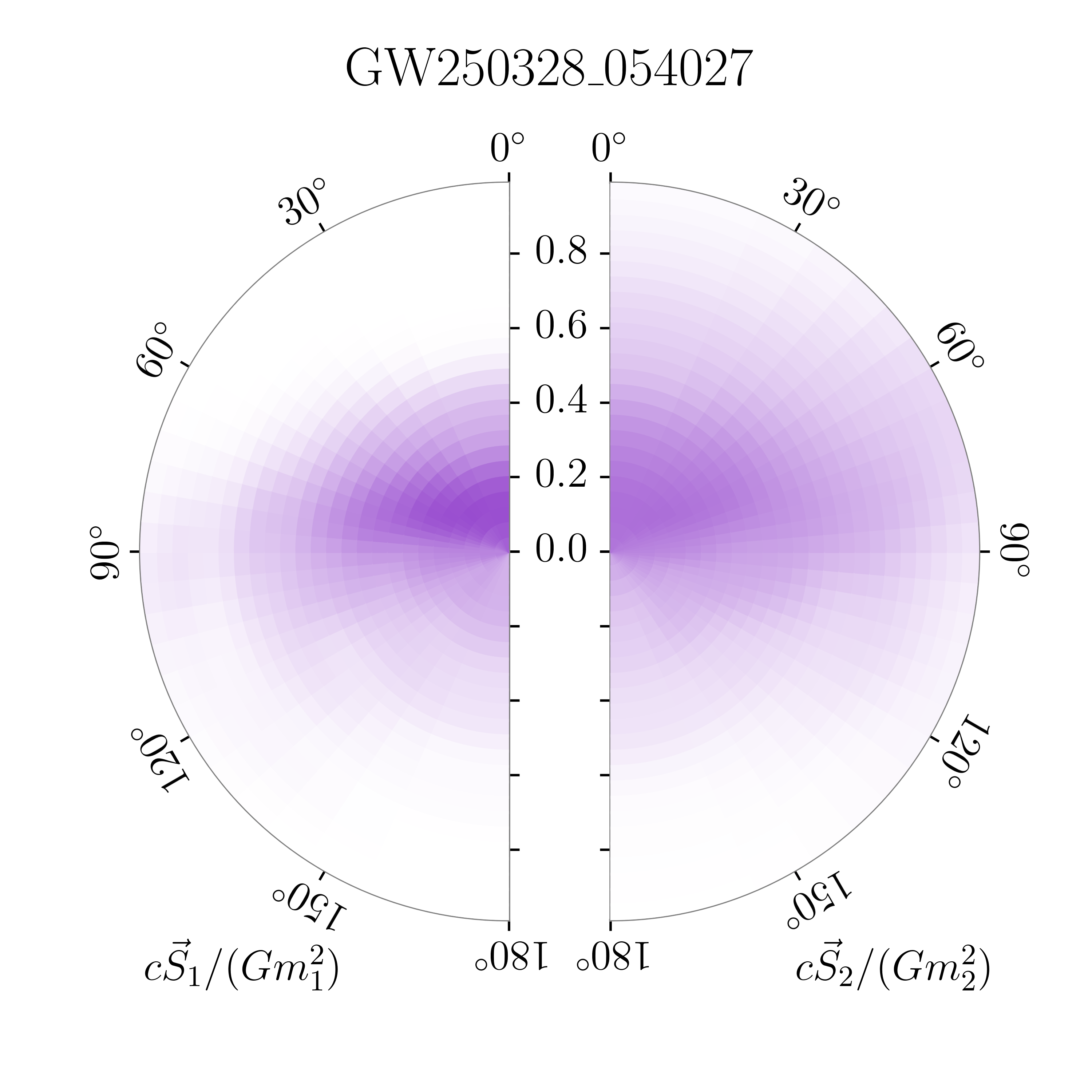}
    \quad
    \includegraphics[width=0.3\textwidth]{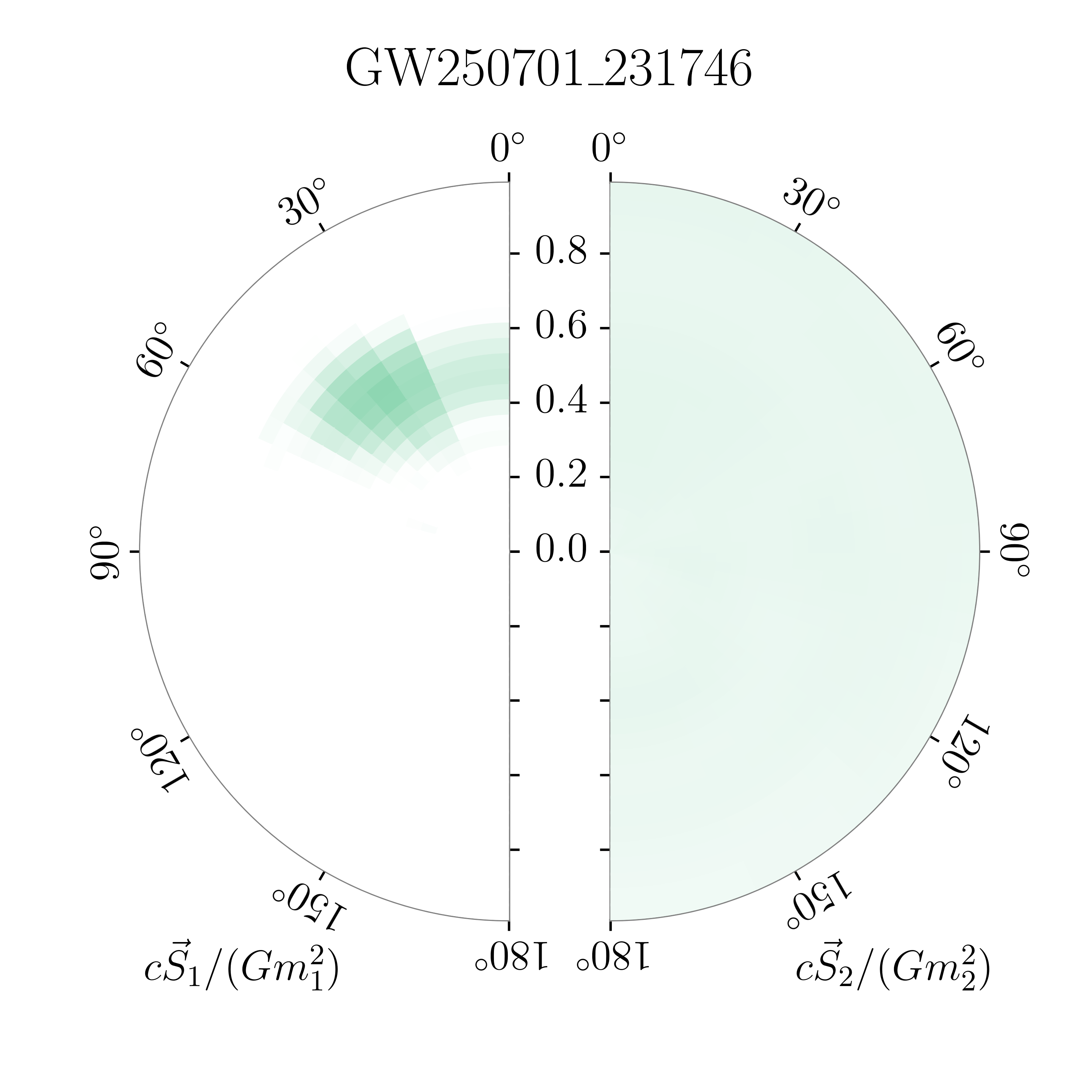}
    \quad
    \includegraphics[width=0.3\textwidth]{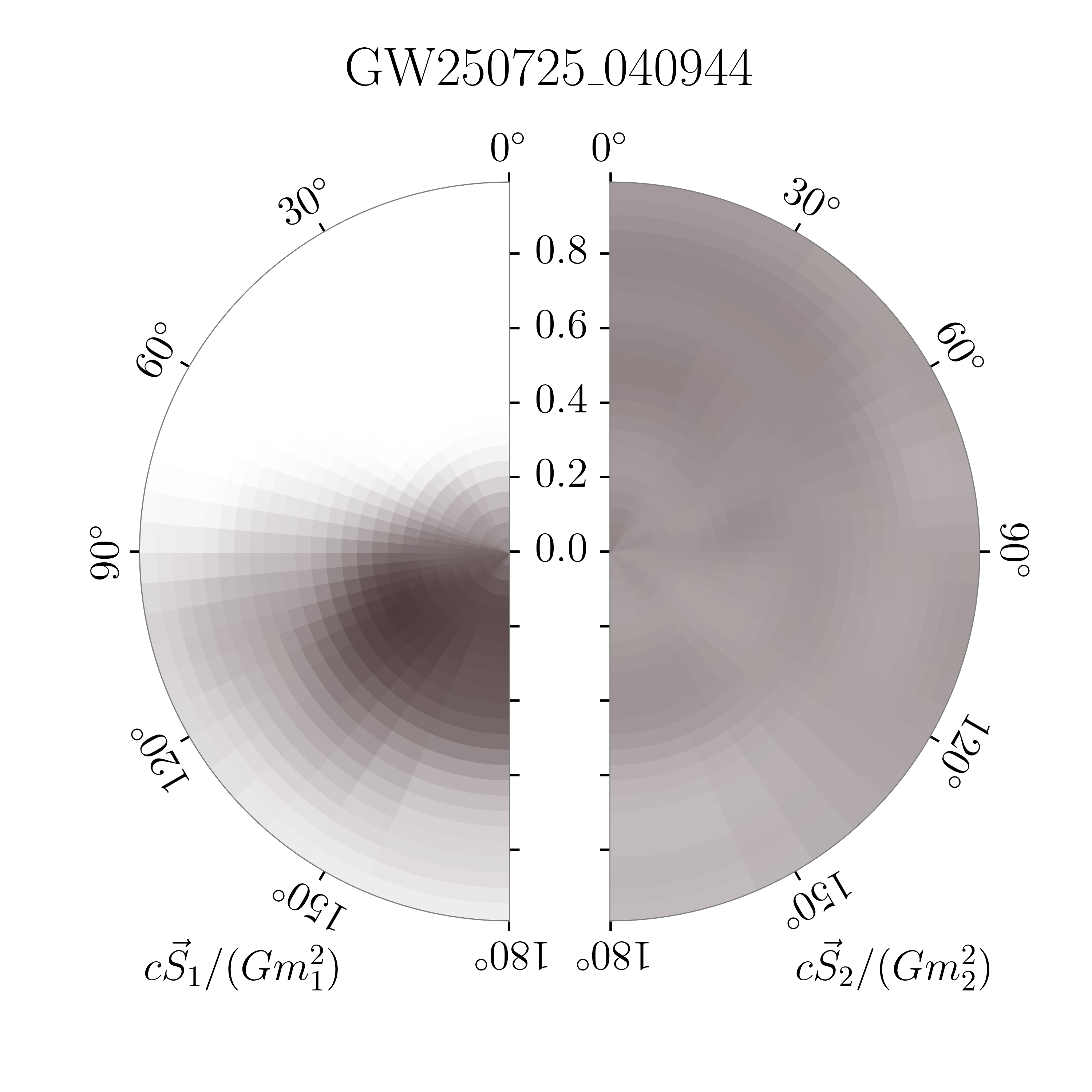}
    \quad
    \includegraphics[width=0.3\textwidth]{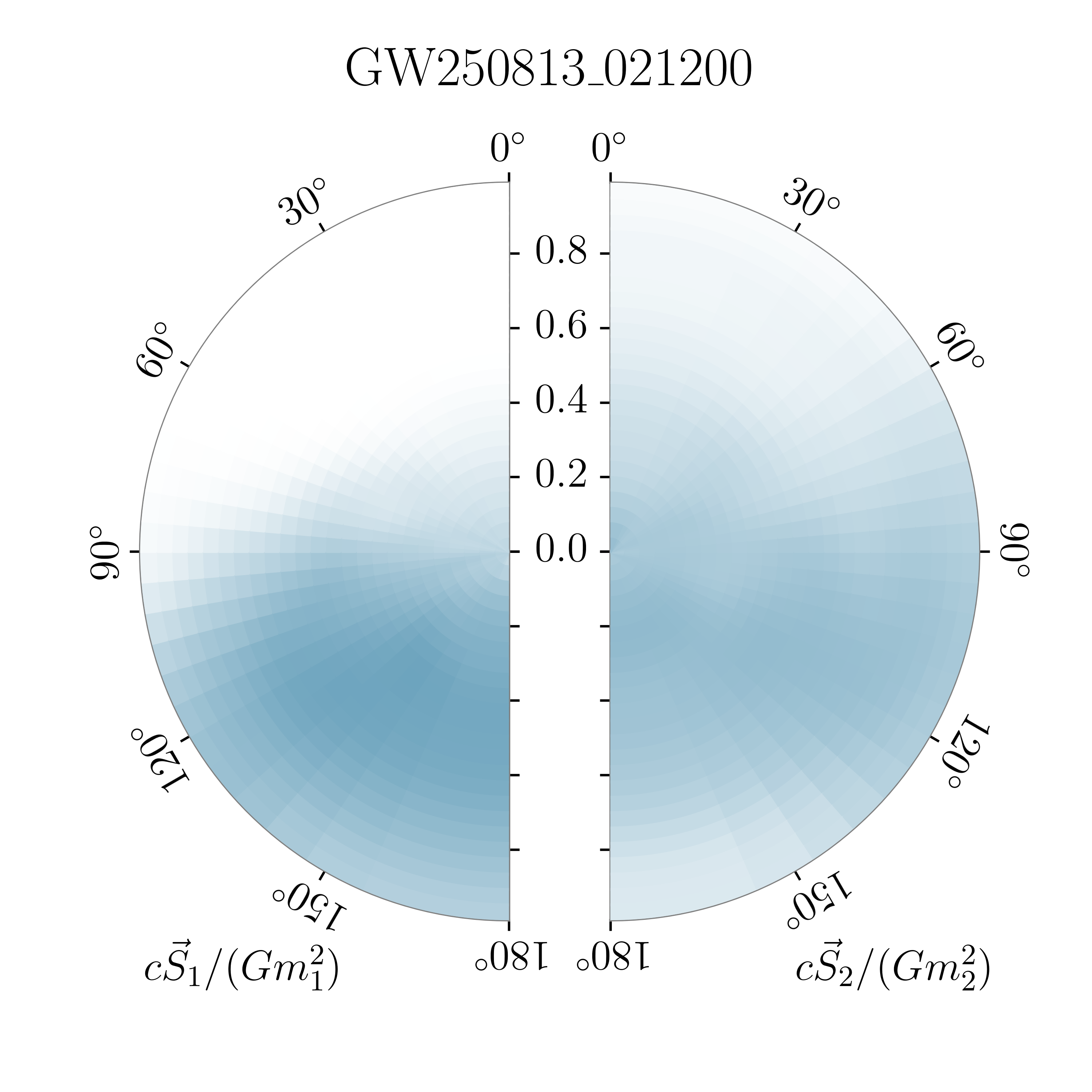}
    \quad
    \includegraphics[width=0.3\textwidth]{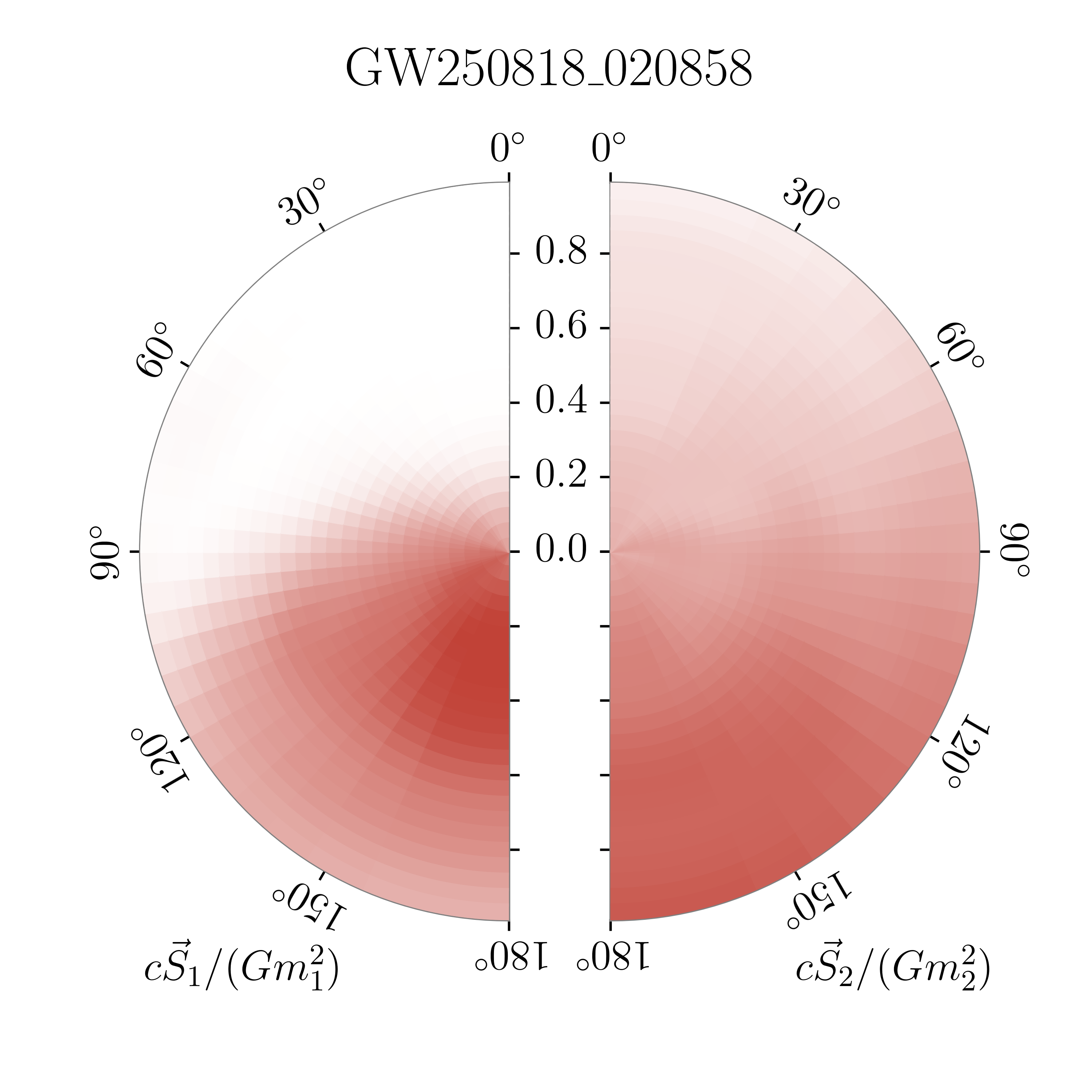}
    \quad
    \includegraphics[width=0.3\textwidth]{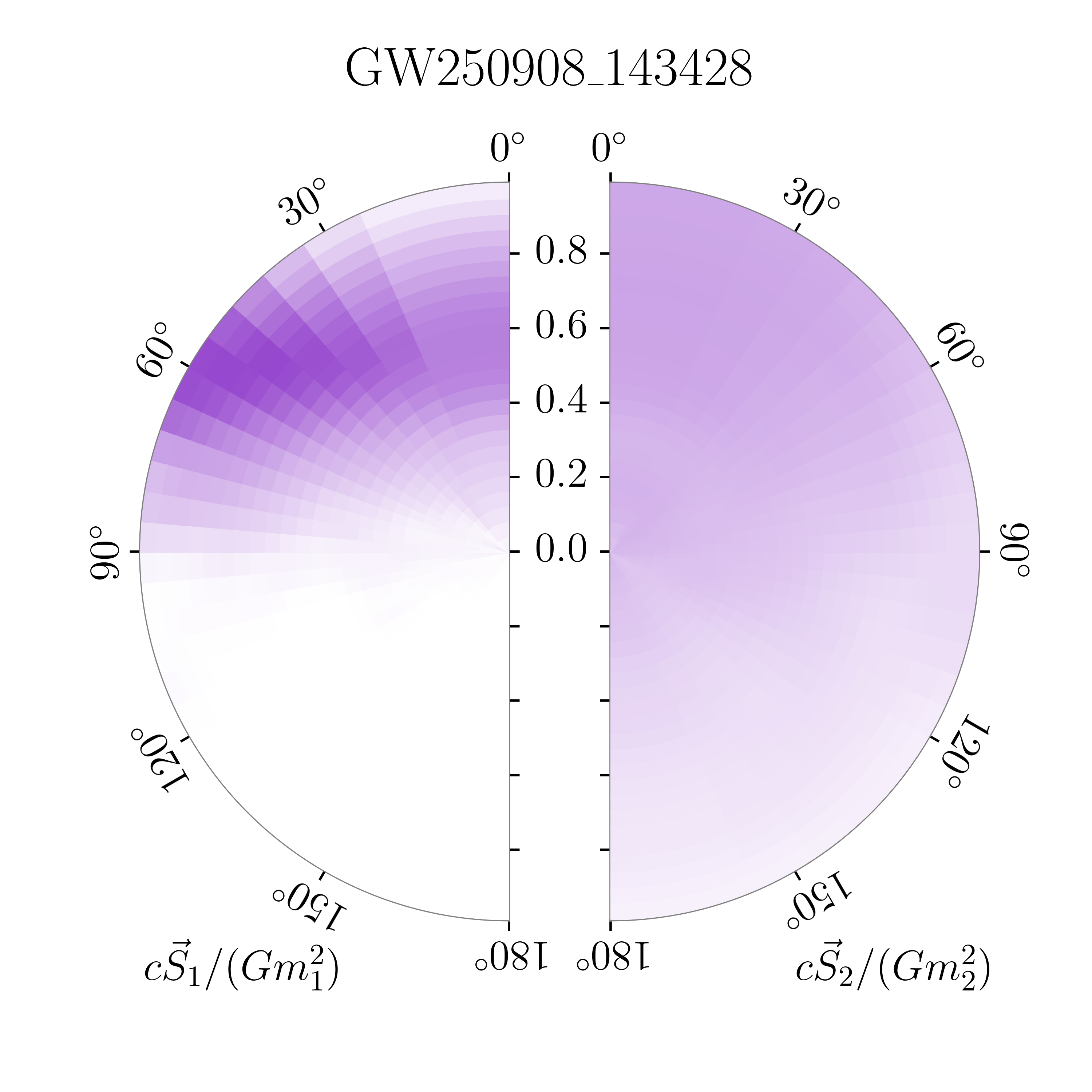}
    \quad
    \includegraphics[width=0.3\textwidth]{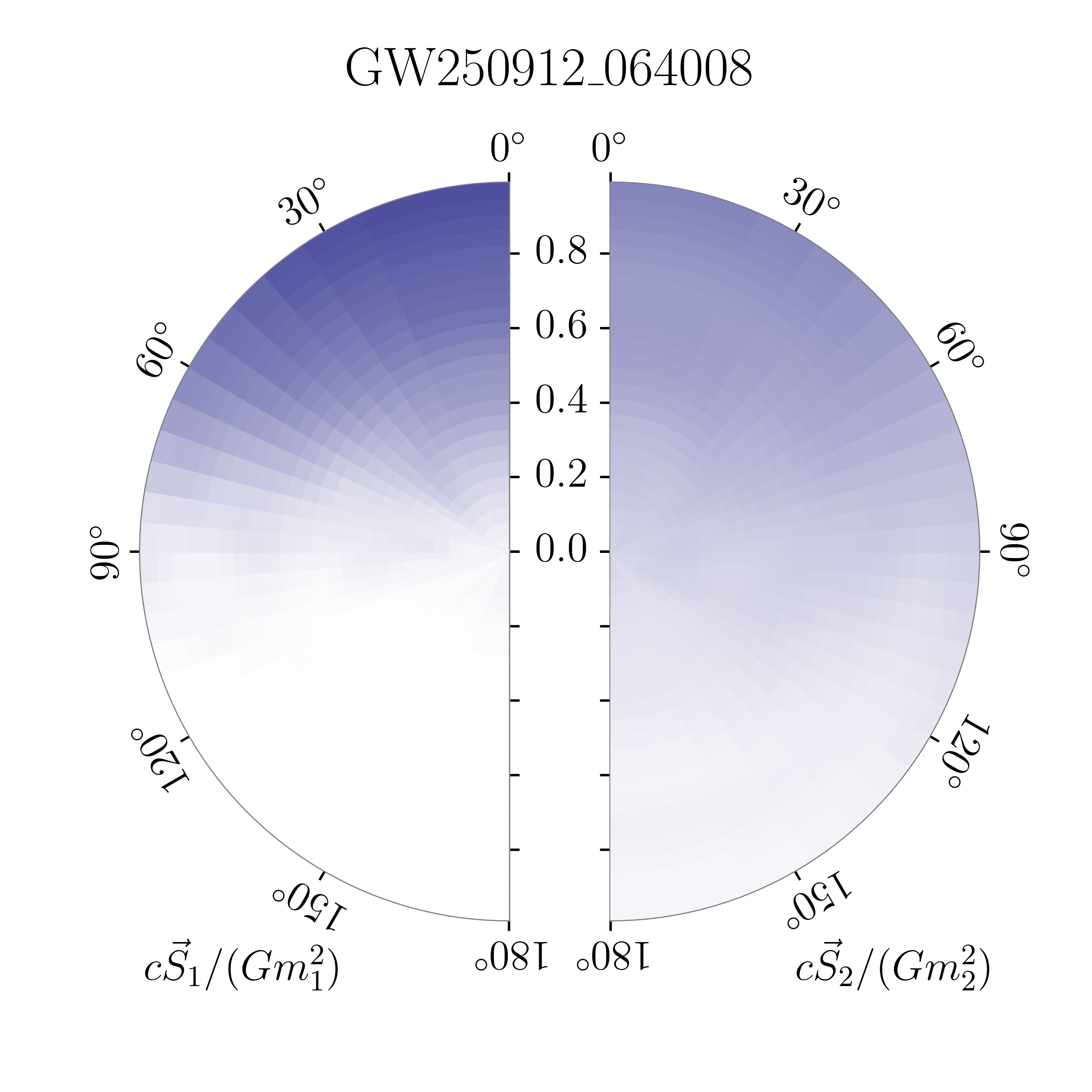}
    \quad
    \includegraphics[width=0.3\textwidth]{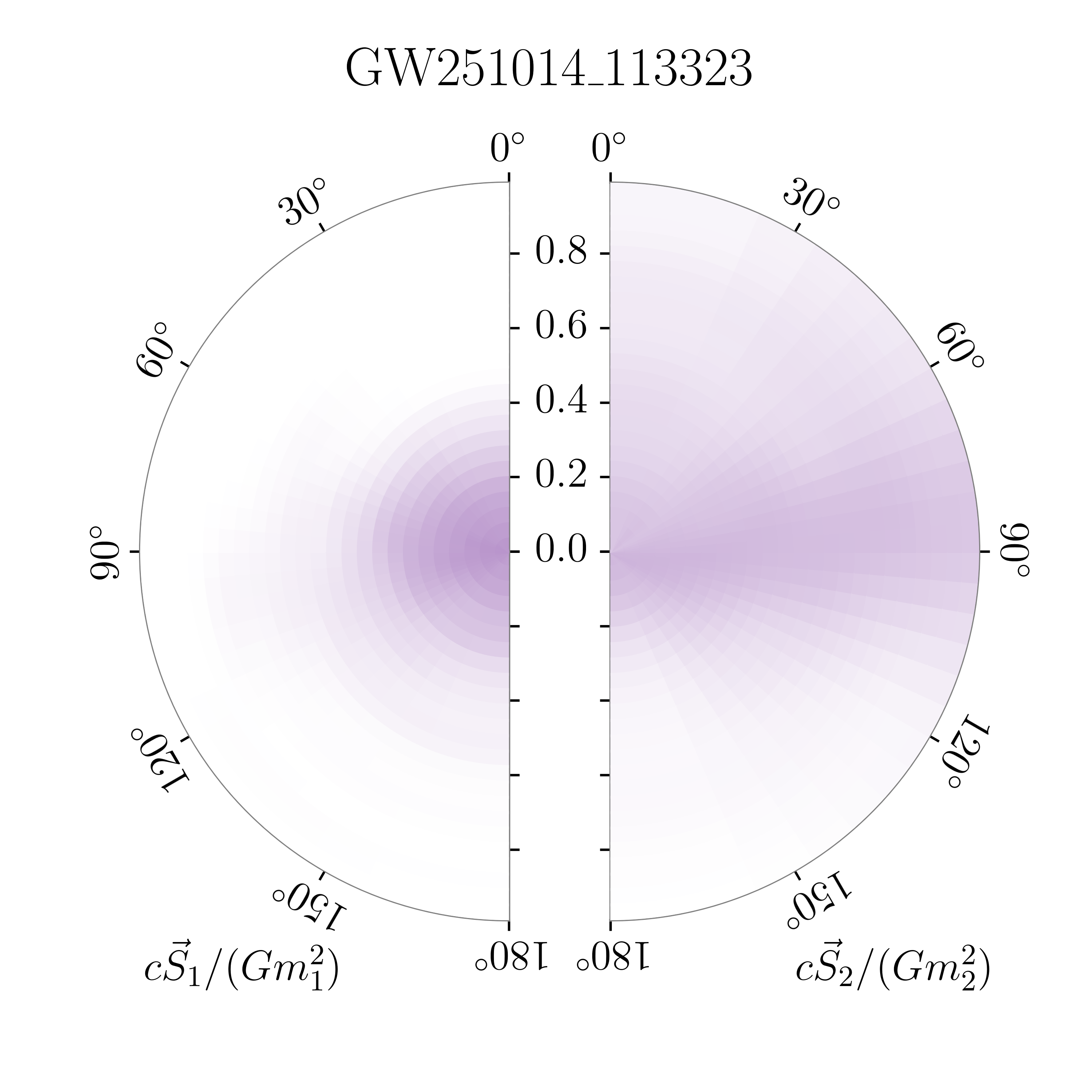}
    \caption{\label{fig:lcomp_spin_pos} Posterior probability distributions for the 
     dimensionless component spins $\vecspinone = c\mathbf{S}_{1}/(G\massone^{2})$ and 
    $\vecspintwo = c\mathbf{S}_{2}/(G\masstwo^{2})$ (with $\mathbf{S}_{1}$ and $\mathbf{S}_{2}$ the spin vectors of the components) relative to the orbital plane, 
    marginalized over azimuthal angles, for candidates \FULLNAME{GW250211_022546}{}, \FULLNAME{GW250328_054027}{}, \FULLNAME{GW250701_231746}, \FULLNAME{GW250725_040944}{}, \FULLNAME{GW250813_021200}{}, \FULLNAME{GW250818_020858}{}, \FULLNAME{GW250908_143428}{}, \FULLNAME{GW250912_064008}{}, and \FULLNAME{GW251014_113323}. In these plots, the histogram bins are constructed linearly in spin
    magnitude and the cosine of the tilt angles such that they contain equal prior probability.}
\end{figure*}

Figure~\ref{fig:lcomp_spin_pos} shows the posterior distribution of the source component spin
magnitudes $\chi_i$ and tilt angles $\spintilt{i}$ inferred for a subset of the analyzed candidates.
These candidates are highlighted due to their spin posteriors, 
exceptional nature aside from their spin, or presence of systematic differences in the inferences made with different
waveform models (Section~\ref{subsec:waveform-consistency}).
In many other cases the component spins of the sources are poorly measured and our posteriors
are similar to our priors. For those binaries where $\chieff$ is constrained to be relatively small,
the posteriors of the component spins may be concentrated in the equatorial plane even without 
positive evidence for precession, due to ruling out spins either relatively aligned or anti-aligned 
with the orbital angular momentum~\citep{2017PhRvL.118v1101A}.

Of the sources analyzed from \ac{O4c}, \FULLNAME{\spinonemostBBH}{} is inferred to have 
the highest primary spin magnitude, $\spinone = \spinoneuncert{\spinonemost}$.
Other systems that we inferred to have high primary spins are, in descending order from most to least likely to have higher primary spin magnitude, the sources of \FULLNAME{\spinonemostsecondBBH}{} and \FULLNAME{GW250211_022546} with primary spin magnitudes of $\spinone = \spinoneuncert{\spinonemostsecondBBH}$, and $\spinoneuncert{GW250211_022546}$, respectively.

The final spin $\chif$ of the remnant \ac{BH} following coalescence has contributions 
from the orbital angular momentum at merger and the spin angular momenta of the 
binary components.
It is determined for our \ac{BBH} candidates from the inferred component masses
and spins, using fits to numerical-relativity simulations~\citep{GWTC:Methods}.
The candidate whose source most probably has the highest $\chif$ is \FULLNAME{\finalspinmostBBH}{} with $\chif = \finalspinuncert{\finalspinmostBBH}$.

\subsection{Localization} 
\label{subsec:Localization}

As \ac{GW} detectors continue to improve their sensitivity, we are able to detect \ac{GW} sources both in our cosmic neighborhood and out to increasingly large distances.
Nevertheless, during \ac{O4c}, several nearby \ac{BBH} signals were observed.
The source which is most probably the closest of these is
\FULLNAME{\luminositydistanceleastBBH}{}~\citep{2026PhRvL.137g1401A}, with $\DL = \luminositydistanceuncert{\luminositydistanceleastBBH}\,\mathrm{Gpc}$. The sources of \FULLNAME{\luminositydistanceleastBBH}{} and GW241011\_233834, a candidate from \ac{O4b} whose source has luminosity distance $\DL = 0.21^{+0.04}_{-0.04}\,\mathrm{Gpc}$, have the two smallest 90\% credible-interval upper bounds of all of the confident \ac{BBH} sources in \gwtc[\thisgwtcversion{}]~\citep{2019PhRvX...9c1040A, 2021PhRvX..11b1053A, 2023PhRvX..13d1039A, 2026ApJ..1004L..22A, 2026arXiv260527225T}.

The farthest source of the candidates analyzed is most probably that of \FULLNAME{\luminositydistancemost}{}, which is inferred to lie at
$\DL = \luminositydistanceuncert{\luminositydistancemost}\,\mathrm{Gpc}$.
As there are several candidates with sources at similar distances, \FULLNAME{\luminositydistancemost}{}
has only a $\luminositydistancemostpercent \%$ probability of having the most-distant source.
The next most probable to have the most-distant source is 
 \FULLNAME{\luminositydistancemostsecond}{} at 
 $\DL = \luminositydistanceuncert{\luminositydistancemostsecond}\,\mathrm{Gpc}$,
with a $\luminositydistancemostpercentsecond \%$ probability of being the most distant candidate.
These distant candidates are at comparable luminosity distances to the farthest sources detected in \ac{O4b} with a \printFAR[\yr^{-1}]{1}, for example GW241201\_055758 and GW241229\_155844 with $\DL = 7.1^{+4.7}_{-3.8}\,\mathrm{Gpc}$ and $\DL = 6.8^{+5.2}_{-3.4}\,\mathrm{Gpc}$, respectively~\citep{2026arXiv260527225T}.
However, the source of \FULLNAME{\luminositydistancemost}{} has the largest 90\% credible-interval lower bound of all of the confident \ac{CBC} sources in \gwtc[\thisgwtcversion{}]~\citep{2019PhRvX...9c1040A, 2021PhRvX..11b1053A, 2023PhRvX..13d1039A, 2026ApJ..1004L..22A, 2026arXiv260527225T}.

There are \fixme{10} candidates in \ac{O4c} that have a source localization covering $100\, \mathrm{deg}^2$ or less (90\% credible level), \fixme{2} of which are constrained at least as narrowly as GW170817~\citep[$\Delta \Omega=16\, \mathrm{deg}^2$;][]{2019PhRvX...9a1001A}. In particular, the best localized candidate is \FULLNAME{\skyarealeast} with $\Delta \Omega = \skyarea{\skyarealeast}\,\mathrm{deg}^2$, which is the best localization of any \ac{GW} candidate to date~\citep{2019PhRvX...9c1040A, 2021PhRvX..11b1053A, 2023PhRvX..13d1039A, 2026ApJ..1004L..22A, 2026PhRvL.137g1401A, 2026arXiv260527225T}. \FULLNAME{\skyvolMpccubedleastsecondBBH} also has the second tightest three-dimensional localization, with a 90\% credible volume of $\skyvolMpccubed{\skyvolMpccubedleastsecond}~\mathrm{Mpc}^3$. The candidate with the tightest three-dimensional localization from \ac{O4c}, \FULLNAME{\skyvolMpccubedleast}, is also the closest and highest \SNR candidate~\citep{2026PhRvL.137g1401A}. \FULLNAME{\skyvolMpccubedleast} has a 90\% credible volume of $\skyvolMpccubed{\skyvolMpccubedleast}~\mathrm{Mpc}^3$.

\subsection{Multimodality}
\label{subsec:Multimodality}

A few candidates display multimodal posteriors in this release (see the posteriors using default priors in Figure~\ref{fig:1dplot}),
consistent with similar behaviors noted in previous catalogs~\citep{2023PhRvX..13d1039A, 2026ApJ..1004L..22A,2026arXiv260527225T}.
Such multimodality often reflects the intrinsic complexity of the waveform likelihood surface,
particularly in regions where signal models exhibit stronger effects of the
higher-order multipole moments~\citep{2021ApJ...922...76N,2022ApJ...924...79E,2022ApJ...924...39M,2022PhRvD.106b4009C}
or spin precession effects~\citep{2019PhRvX...9a1001A,2020ApJ...892L...3A}.
However, the presence of glitches~\citep{2018CQGra..35o5017P,2021PhRvD.103d4013C,
2022CQGra..39q5004A,2025CQGra..42h5016S}, noise fluctuations at low SNR~\citep{2018PhRvD..98l3021H},
or the overlap of concurrent signals~\citep{2021PhRvD.104h4039R}
can also give rise to multiple posterior modes,
though the last remains unlikely at current detector sensitivities.
Along with other possible factors, these diverse origins contribute to some
degree of multimodality across the catalog. In the discussion below, we
characterize events via multimodality in their \IMRPhenomXPHMST{} posteriors,
keeping in mind their posteriors with other waveforms may be simpler or more
complex.

Most mass posterior distributions are unimodal, as shown in Figure~\ref{fig:1dplot}.
\FULLNAME{GW250204_055259} and \FULLNAME{GW250211_043543} are notable
exceptions, each exhibiting bimodality in the redshifted chirp mass $(1+z)\Mc$, and
therefore the luminosity distance $\DL$ posteriors.
Modes in the mass posterior can correlate with other parameters, including the spin quantities $\chieff$ and $\chip$.
Both candidates have network matched-filter \acp{SNR} below 12.
Even at this low \ac{SNR}, the two chirp-mass modes of \FULLNAME{GW250204_055259} favor different regions of the sky.
For \FULLNAME{GW250211_043543}, the low \ac{SNR} limits our ability to identify correlations between the chirp-mass modes and other parameters.

\subsection{Sampler systematics}
\label{subsec:sampler-consistency}
The results presented here are derived from parameter-estimation analyses employing multiple waveform models and three independent sampling codes, \BILBY, \RIFT, and \DINGO, as described in~\citet{GWTC:Methods}. Variations between posterior distributions from different configurations generally reflect a combination of waveform-model and sampler systematics.
Because not all waveform models are used with all samplers for all candidates, these two sources of systematic uncertainty cannot always be unambiguously disentangled. For \IMRPhenomXPHMST{}, \IMRPhenomXPNR{}, and \SURSEVENDQFOUR, results were obtained solely with the \BILBY sampler.
In \gwtc[5.0], \SEOBNRFIVEPHM{} was used with either \RIFT or \BILBY. In \gwtc[\thisgwtcversion{}], to enable the study of sampler systematics, we used \SEOBNRFIVEPHM{} with \BILBY for every \ac{BBH} candidate and \DINGO where permitted by the analysis configuration, allowing direct assessment of sampler systematics for events analyzed with both.
Following the configuration used in \gwtc[5.0], we also used \SEOBNRFIVEPHM{} with \RIFT on all \ac{BBH} candidates.
During preparation of this manuscript, however, we identified an issue in configuring the \RIFT analysis that unintentionally omitted mode asymmetries in the \SEOBNRFIVEPHM{} model, and suboptimal \RIFT sampling of sky localization and spin parameters for some events.
Neglecting mode asymmetries can affect the measurement of spins, masses, and extrinsic parameters. We expect appreciable effects for only a few events, particularly those with high \ac{SNR}, high masses, and large, misaligned spins~\citep{kolitsidou2025impact,2026PhRvD.113d4049E}. However, the effects cannot be fully separated without new analyses with matched waveform configurations. We therefore retain the comparisons with \RIFT below as descriptions of observed differences, with the caveat that the effects can only partly be attributed to sampler systematics.

We generally observe good agreement between \BILBY and \DINGO
with isolated cases in which the component mass posteriors recovered by \DINGO exhibit longer tails, most noticeably for \FULLNAME{GW250213_151127}{}, \FULLNAME{GW250911_074639}{}, and \FULLNAME{GW250906_122359}{}.
For those events, which have network \acp{SNR} between 9 and 12, the component mass posteriors recovered by \RIFT have shorter tails than the \BILBY results, indicating that sampling in this region is generally more sensitive to analysis choices.
Some \DINGO results were excluded due to low sampling efficiency~\citet{GWTC:Methods}; this affects 13 out of the 54 candidates for which \DINGO could be used.

All three samplers generally agree across the full \ac{SNR} range for most of the parameters measured. 
Below a network \ac{SNR} of 11, we find good overall agreement between \BILBY and \RIFT, though we also find a small number of cases in which the primary spin posteriors between \BILBY and \DINGO agree while \RIFT shows more support for low spin magnitudes.
At \ac{SNR} values above 11, this effect becomes more frequent and more pronounced, with some posteriors showing no support for extremal spin magnitudes $|\chi_1| > 0.8$ even when both other samplers do.
Where \RIFT differs in sky localization and mass-related parameters, it typically shows greater support for equal masses and broader sky localization posteriors, with discrepancies becoming more pronounced as \ac{SNR} increases. These differences also occur in low-\ac{SNR} events whose spin posteriors agree between samplers; in such cases, sampler systematics are the most likely explanation, although a contribution from the omitted mode asymmetries cannot be excluded.

\subsection{Waveform systematics}
\label{subsec:waveform-consistency}

\begin{figure*}
    \centering
    \includegraphics[width=\textwidth]{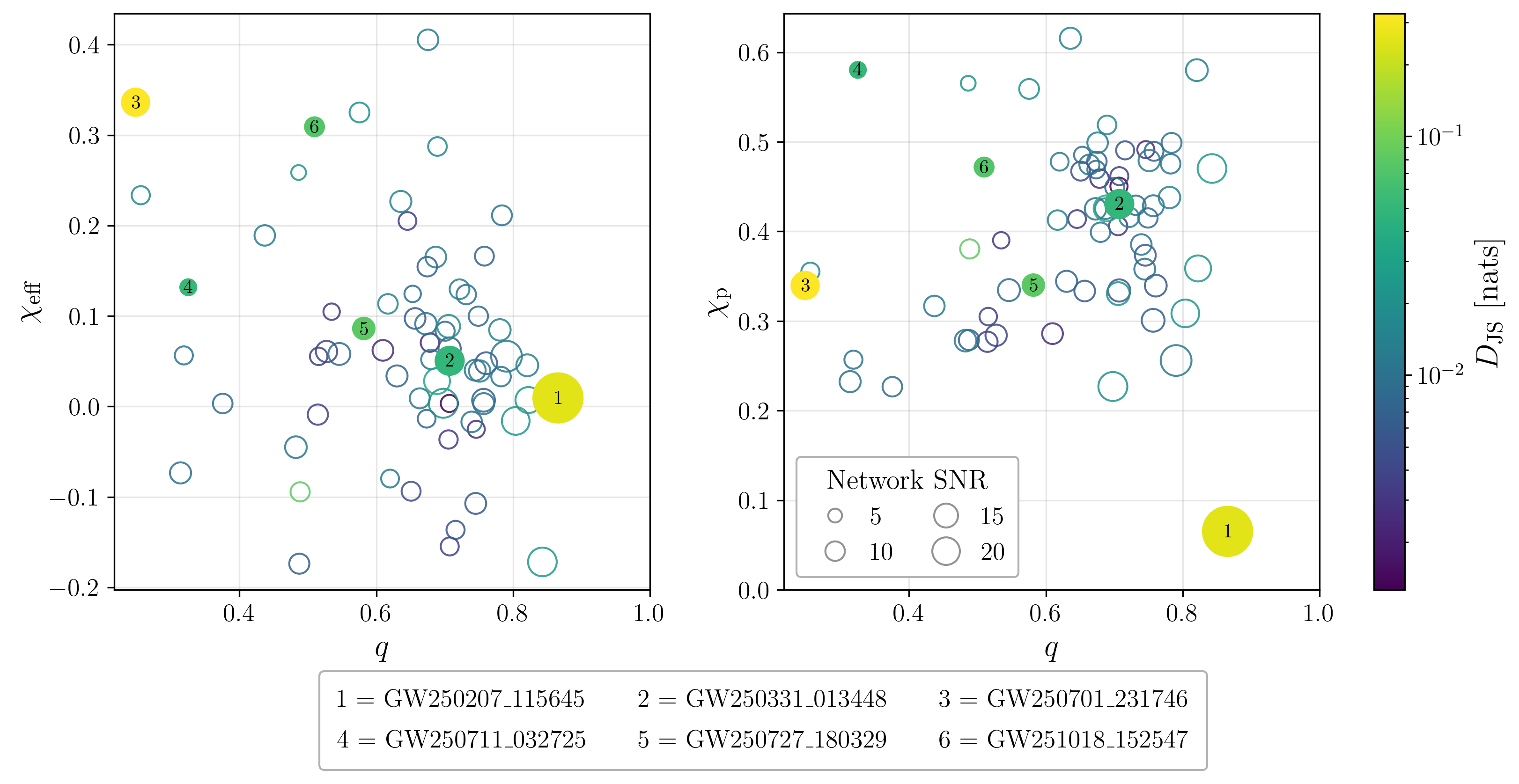}
\caption{\label{fig:wf_sys_jsd} 
Distribution of the largest \ac{JSD} between any two waveform models for the \ac{O4c} events in \gwtc[\thisgwtcversion{}] as a function of mass ratio $\mratio$, effective inspiral spin $\chieff$, and effective precession spin $\chip$, using the median point estimate from \IMRPhenomXPHMST{} to position the markers. The marker size indicates the network matched-filter \ac{SNR}. The numbers chronologically label the events that exceed at least one of the waveform-systematics thresholds and are discussed in more detail in the main text.
}
\end{figure*}

\begin{figure*}
    \centering
    \includegraphics[width=\textwidth]{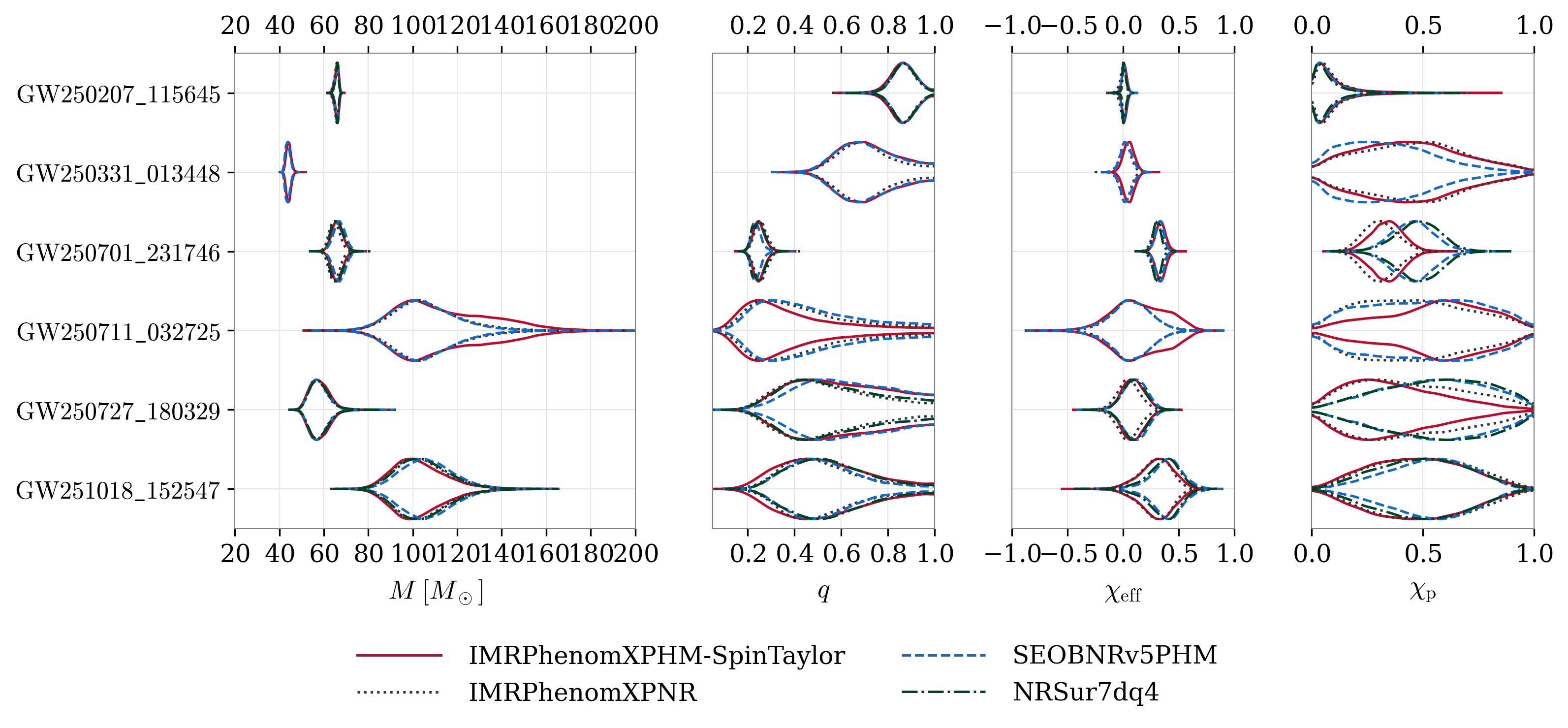}
\caption{\label{fig:wf_systematics} Marginal probability distributions for the source total mass $\Mtot$, mass ratio $\mratio$, effective inspiral spin
$\chieff$, and effective precession spin $\chip$ for the \gwtcSixNumSignificantEvents{} \ac{O4c} events that exceed at least one of waveform-systematics thresholds for one parameter. 
}
\end{figure*}

In this subsection, we assess the impact of waveform-model systematics on the inferred source properties of the candidates in our catalog. 
Using three statistical measures and conservative thresholds to assess agreement between posterior distributions, we identify \gwtcSixNumSignificantEvents{} of the \ALLBELOWFARTHRESHTRIGGERSNOTVETOED{} events presented in \gwtc[\thisgwtcversion{}] for investigation of potentially relevant waveform-model systematics.
Consistent with previous analyses~\citep{2016PhRvX...6d1014A,2019PhRvX...9c1040A,2019PhRvX...9a1001A,2021PhRvX..11b1053A,2023PhRvX..13d1039A,2026ApJ..1004L..22A,2026arXiv260527225T}, differences between waveform models are generally small compared with the statistical uncertainties, with differences only appearing for a small number of parameters, indicating that waveform-model systematics are subdominant for the large majority of events.

The results presented here are derived from parameter-estimation analyses with multiple quasi-circular waveform models using \BILBY, as described in~\citet{GWTC:Methods}. For each \ac{BBH} candidate, the data are analyzed with the frequency-domain waveform models \IMRPhenomXPHMST{} and \IMRPhenomXPNR{}, and the time-domain waveform model \SEOBNRFIVEPHM{}. The time-domain \SURSEVENDQFOUR{} model is also used for candidates whose source properties lie within its domain of validity. {For a few events (\FULLNAME{GW250629_121304}{}, \FULLNAME{GW250727_180329}{}, \FULLNAME{GW250830_032709}{}, and \FULLNAME{GW251031_185915}{}), the mass-ratio posteriors are mildly influenced by the narrower priors adopted for \SURSEVENDQFOUR{}. In all cases, however, the effects are small compared with the statistical uncertainties.}

We previously identified an issue in the implementation of the equatorial-asymmetry effects resulting in an unphysical violation of parity symmetry in the \IMRPhenomXPNR{} and \SURSEVENDQFOUR{} models, and to a lesser degree in the \SEOBNRFIVEPHM{} model~\citep{2026arXiv260527225T,2026arXiv260910345E,2021PhRvD.104h4003M}. 
Because the antisymmetric contribution is subdominant, we do not expect this issue to affect most posteriors, except potentially those of high-mass sources with substantial support for orbital precession. 
To gauge its possible impact on our assessment of waveform systematics, we performed additional parameter-estimation analyses for several events with large or misaligned spins using corrected models. We found the impact to be negligible.

We use three metrics to quantify statistical differences between the one-dimensional posterior distributions obtained with different waveform models, as described in Section~6.1 of~\citet{GWTC:Methods}: 1) the \ac{JSD} $D_{\rm JS}$~\citep{1991ITIT...37..145L}, 2) the normalized median shift $\Delta$, which measures the displacement between two posterior medians relative to the average width of their 90\% credible intervals, and 3) the credible-interval overlap fraction $\xi$, or its complement $\bar{\xi} \equiv 1-\xi$, which quantifies the non-overlap between the 90\% credible intervals of two posterior distributions.

We calculate all three metrics for the mass, spin, distance, and inclination parameters of every event and for all pairs of waveform models in \gwtc[\thisgwtcversion{}]. Across all parameters, the median of the maximum $D_{\rm JS}$ is \gwtcSixMedianMaxJS{}~nat. The corresponding medians are $\gwtcSixMedianMaxMedianShift{}$ for the maximum $\Delta$ and $\gwtcSixMedianMaxCINonOverlap{}$ for the maximum $\bar{\xi}$.

To select results to investigate, we adopt the thresholds: $D_{\rm JS} \geq 0.05$~nat, $\Delta \geq 0.3$, or $\bar{\xi} \geq 0.2$. The thresholds are chosen conservatively to maintain consistency with previous catalogs~\citep{2026ApJ..1004L..22A,2026arXiv260527225T} while identifying potentially relevant waveform systematics beyond the most extreme cases. Exceeding any one of these thresholds does not invalidate the result, but indicates that waveform-dependent effects should be considered when interpreting the affected parameter. For the \ac{O4c} results, these thresholds correspond to the \gwtcSixMaxJSPercentile{}rd, \gwtcSixMaxMedianShiftPercentile{}th, and \gwtcSixMaxCINonOverlapPercentile{}th percentiles of the distributions of the maximum $D_{\rm JS}$, $\Delta$, and $\bar{\xi}$, respectively.
Figure~\ref{fig:wf_sys_jsd} shows the distribution of the maximum $D_{\rm JS}$ across all waveform-model comparisons for the mass ratio and effective spin parameters of the \ac{O4c} events. Most events have results that lie well below the adopted thresholds, without evident concentration of large divergences in any single region of the parameter space.

Six events have posteriors that exceed at least one threshold for one or more parameters: \FULLNAME{GW250207_115645}{}, \FULLNAME{GW250331_013448}{}, \FULLNAME{GW250701_231746}{}, \FULLNAME{GW250711_032725}{}, \FULLNAME{GW250727_180329}{}, and \FULLNAME{GW251018_152547}{}. 
These events are numbered chronologically in Figure~\ref{fig:wf_sys_jsd}.
Figure~\ref{fig:wf_systematics} shows selected posterior distributions for them, while Table~\ref{tab:wfsystematics} presents the median values and symmetric 90\% credible intervals for the \ac{SNR} and selected source parameters inferred with each waveform model. 
The most often affected parameters are the spins, while neither the luminosity distance nor the inclination exceed any of the adopted systematics thresholds. 
We discuss the \gwtcSixNumSignificantEvents{} selected \ac{O4c} events below, focusing on the parameters that exhibit the largest waveform-dependent posterior differences.

\begin{enumerate}
\item \FULLNAME{GW250207_115645}{} 
was previously presented in~\citet{2026PhRvL.137g1401A}, with emphasis on its high \ac{SNR}, similarity to GW150914, small component spins, and precise localization. Two of the systematics metrics exceed their adopted thresholds for $\chieff$, with $D_{\rm JS} = \systematicsJS{GW250207_115645}$~nat and $\bar{\xi}=\systematicsCINonOverlap{GW250207_115645}$. The \IMRPhenomXPNR{} analysis favors a lower $\chieff$ than the other three waveform models. Nevertheless, $\chieff$ remains tightly constrained, and the conclusions of~\citet{2026PhRvL.137g1401A} are unchanged. This event illustrates how high \ac{SNR} observations can reveal small modeling differences even in comparatively well-modeled regions of the \ac{BBH} parameter space. 
\item \FULLNAME{GW250331_013448}{}
was observed with a moderate network \ac{SNR}. The \ac{JSD} and the credible-interval non-overlap marginally reach their respective thresholds for $\chieff$, with $D_{\rm JS} = \systematicsJS{GW250331_013448}$~nat and $\bar{\xi} = \systematicsCINonOverlap{GW250331_013448}$. The \IMRPhenomXPHMST{} analysis favors a higher value of $\chieff$ than the other two available waveform models. The $\chip$ posteriors also show mild differences, although they span the full prior range.
\item \FULLNAME{GW250701_231746}{} 
was a moderately loud, single-detector event observed only in \ac{LLO}, but no data-quality issues were identified at the time of the event. All four waveform models infer an unequal-mass \ac{BBH} with positive $\chieff$ and support for spin precession, but they infer significantly different amounts of precession. The $\chip$ posterior exceeds the thresholds for all three metrics, with $D_{\rm JS} = \systematicsJS{GW250701_231746}$~nat, $\Delta=\systematicsMedianShift{GW250701_231746}$ and $\bar{\xi}=\systematicsCINonOverlap{GW250701_231746}$. The two phenomenological waveform models prefer smaller $\chip$ than the \SEOBNRFIVEPHM{} and \SURSEVENDQFOUR{} models. Despite the differences in $\chip$, all four models recover a precession \ac{SNR}~\citep{2021PhRvD.103l4023G} $\rho_{\rm p} > 3.5$ at 90\% credibility, providing additional evidence for precession. The inferred inclination is broad but consistent between the four models. The mass parameters are broadly in agreement across the four models. Consistent with the inferred unequal mass-ratio, all models recover appreciable higher-mode content, with a median \ac{SNR} of approximately $6$ in the $(3,\pm 3)$-modes.
\item \FULLNAME{GW250711_032725}{}
was a low-\ac{SNR} event sourced by a high-mass \ac{BBH}. As expected for a weak signal, its posteriors are generally broad, have extended tails, or are prior dominated. The \ac{JSD} between the primary source component-mass posteriors $m_1$ obtained with the \IMRPhenomXPHMST{} model and those obtained with the other models marginally reaches the threshold, with $D_{\rm JS}=\systematicsJS{GW250711_032725}$~nat. The \IMRPhenomXPHMST{} posterior has a more extended tail toward higher mass.
\item \FULLNAME{GW250727_180329}{}
was a moderately loud \ac{BBH} event. 
The posteriors obtained with the four waveform models agree well for most parameters. For $\chip$, however, the \ac{JSD} and the normalized median shift exceed their respective thresholds, with $D_{\rm JS} = \systematicsJS{GW250727_180329}$~nat and $\Delta=\systematicsMedianShift{GW250727_180329}$. Similarly to \FULLNAME{GW250701_231746}{}, the two phenomenological models prefer less spin precession than \SEOBNRFIVEPHM{} and \SURSEVENDQFOUR{}, and the inferred inclination is broad and consistent between the models. Although the mass-ratio posteriors are broad, all four models disfavor equal masses.  
\item \FULLNAME{GW251018_152547}{}
was a \ac{BBH} signal with a heavy source. Most posteriors are broad and in agreement, but the \ac{JSD} and the credible-interval non-overlap exceed the adopted thresholds for $\chieff$, with $D_{\rm JS}=\systematicsJS{GW251018_152547}$~nat and $\bar{\xi}=\systematicsCINonOverlap{GW251018_152547}$. The phenomenological waveform models favor a smaller value of $\chieff$ than the other models. The $\chip$ posterior is broad, and the distribution of the precession \ac{SNR} is consistent with that expected for a non-precessing signal~\citep{2021PhRvD.103l4023G}.
\end{enumerate}

The waveform-dependent differences in the \gwtcSixNumSignificantEvents{} events are small and occur in regimes where such differences are expected given the current state of \ac{BBH} waveform modeling; see Section~2.1 of~\citet{GWTC:Methods} for modeling details. For high-\ac{SNR} signals, small modeling differences can become comparable to or larger than the statistical uncertainty. Unequal-mass or precessing systems probe regions in which numerical-relativity simulations remain comparatively sparse and can therefore be sensitive to differences between waveform models, particularly in their treatment of precession and higher-order modes. In addition, for weak, or high-mass signals, waveform models can respond differently to features in a particular noise realization, leading to differences between posterior distributions.

The trends in \gwtc[\thisgwtcversion{}] are qualitatively consistent with findings from previous catalogs~\citep{2019PhRvX...9c1040A, 2021PhRvX..11b1053A, 2024PhRvD.109b2001A, 2023PhRvX..13d1039A, FocusIssueGWTC4, FocusIssueGWTC5}, where waveform-dependent differences were likewise generally small compared with the statistical uncertainties and limited to a small number of events and parameters. 
The appropriate treatment of these differences depends on the specific application; several methodologies have been proposed~\citep[e.g.,][]{2017CQGra..34j4002A,2025ApJ...993L..25A}. 
Posterior samples from each waveform model, together with all systematics metrics, are available in the accompanying data release.

\begin{wf_sys_table}
{\scriptsize
\startlongtable
\begin{deluxetable*}{l c c c c c c c c c c}
    \tablewidth{0pt}
    \tabletypesize{\scriptsize}
    \tablecaption{\label{tab:wfsystematics} Medians and $90\%$ symmetric credible intervals for \ac{SNR} and selected source properties as inferred by different waveform models.}
    \tablehead{
        \colhead{Candidate} & \colhead{Model} & \colhead{$\mathrm{SNR}$} & \colhead{$\underset{\displaystyle [M_\odot]}{M}$} & \colhead{$q$} & \colhead{$\underset{\displaystyle [M_\odot]}{m_1}$} & \colhead{$\underset{\displaystyle [M_\odot]}{m_2}$} & \colhead{$\chi_{\mathrm{eff}}$} & \colhead{$\chi_{\mathrm{p}}$} & \colhead{$\underset{\displaystyle [\mathrm{Gpc}]}{D_{\mathrm{L}}}$} & \colhead{$\underset{\displaystyle [\mathrm{rad}]}{\theta_{\rm JN}}$}
    }

    \startdata
    $\mathrm{GW250207\_115645}$ & {\tiny \IMRPhenomXPHMST} & {$68.9^{+0.1}_{-0.1}$} & {$65.9^{+1.2}_{-1.8}$} & {$0.87^{+0.09}_{-0.09}$} & {$35.3^{+1.8}_{-1.9}$} & {$30.6^{+1.6}_{-2.0}$} & {$0.01^{+0.04}_{-0.04}$} & {$0.07^{+0.21}_{-0.05}$} & {$0.20^{+0.14}_{-0.07}$} & {$1.14^{+0.18}_{-0.44}$}\\
    (\INSTRUMENTS{GW250207_115645}) & {\tiny \SURSEVENDQFOUR} & {$68.9^{+0.1}_{-0.1}$} & {$65.96^{+0.95}_{-1.54}$} & {$0.87^{+0.08}_{-0.08}$} & {$35.2^{+1.6}_{-1.7}$} & {$30.6^{+1.5}_{-1.7}$} & {$0.01^{+0.03}_{-0.03}$} & {$0.05^{+0.14}_{-0.04}$} & {$0.19^{+0.12}_{-0.05}$} & {$1.18^{+0.14}_{-0.36}$}\\
     & {\tiny \SEOBNRFIVEPHM} & {$68.9^{+0.1}_{-0.1}$} & {$65.94^{+1.00}_{-1.47}$} & {$0.87^{+0.08}_{-0.08}$} & {$35.2^{+1.7}_{-1.7}$} & {$30.7^{+1.5}_{-1.7}$} & {$0.01^{+0.04}_{-0.03}$} & {$0.06^{+0.14}_{-0.05}$} & {$0.18^{+0.11}_{-0.05}$} & {$1.21^{+0.13}_{-0.34}$}\\
     & {\tiny \IMRPhenomXPNR} & {$68.9^{+0.1}_{-0.1}$} & {$65.6^{+1.2}_{-1.9}$} & {$0.86^{+0.09}_{-0.08}$} & {$35.2^{+1.7}_{-1.8}$} & {$30.4^{+1.6}_{-2.0}$} & {$-0.00^{+0.03}_{-0.05}$} & {$0.07^{+0.17}_{-0.05}$} & {$0.19^{+0.13}_{-0.06}$} & {$1.17^{+0.16}_{-0.41}$}\\
    \hline
    \rowcolor{lightgray}
    $\mathrm{GW250331\_013448}$ & {\tiny \IMRPhenomXPHMST} & {$23.9^{+0.1}_{-0.2}$} & {$44.1^{+1.8}_{-1.5}$} & {$0.71^{+0.24}_{-0.17}$} & {$25.8^{+3.5}_{-3.5}$} & {$18.2^{+3.0}_{-2.5}$} & {$0.05^{+0.08}_{-0.08}$} & {$0.43^{+0.40}_{-0.33}$} & {$0.65^{+0.11}_{-0.18}$} & {$0.55^{+0.44}_{-0.35}$}\\
    \rowcolor{lightgray}
    (\INSTRUMENTS{GW250331_013448}) & {\tiny \SEOBNRFIVEPHM} & {$23.8^{+0.1}_{-0.2}$} & {$43.7^{+1.9}_{-1.5}$} & {$0.70^{+0.24}_{-0.17}$} & {$25.7^{+3.7}_{-3.6}$} & {$18.0^{+3.0}_{-2.5}$} & {$0.03^{+0.09}_{-0.08}$} & {$0.32^{+0.38}_{-0.26}$} & {$0.65^{+0.11}_{-0.18}$} & {$0.50^{+0.44}_{-0.33}$}\\
    \rowcolor{lightgray}
     & {\tiny \IMRPhenomXPNR} & {$23.9^{+0.2}_{-0.2}$} & {$43.9^{+1.8}_{-1.6}$} & {$0.70^{+0.23}_{-0.16}$} & {$25.9^{+3.4}_{-3.5}$} & {$18.0^{+2.9}_{-2.4}$} & {$0.02^{+0.08}_{-0.08}$} & {$0.46^{+0.38}_{-0.36}$} & {$0.62^{+0.12}_{-0.18}$} & {$0.57^{+0.45}_{-0.35}$}\\
    \hline
    $\mathrm{GW250701\_231746}$ & {\tiny \IMRPhenomXPHMST} & {$22.5^{+0.1}_{-0.2}$} & {$65.9^{+4.3}_{-3.9}$} & {$0.25^{+0.05}_{-0.04}$} & {$52.8^{+4.8}_{-4.5}$} & {$13.1^{+1.4}_{-1.2}$} & {$0.34^{+0.07}_{-0.07}$} & {$0.34^{+0.11}_{-0.12}$} & {$0.48^{+0.19}_{-0.21}$} & {$1.17^{+1.25}_{-0.45}$}\\
    (\INSTRUMENTS{GW250701_231746}) & {\tiny \SURSEVENDQFOUR} & {$22.5^{+0.1}_{-0.2}$} & {$65.7^{+4.6}_{-3.9}$} & {$0.25^{+0.04}_{-0.04}$} & {$52.7^{+5.2}_{-4.5}$} & {$13.0^{+1.2}_{-1.1}$} & {$0.30^{+0.06}_{-0.06}$} & {$0.48^{+0.15}_{-0.17}$} & {$0.50^{+0.16}_{-0.22}$} & {$1.09^{+1.29}_{-0.34}$}\\
     & {\tiny \SEOBNRFIVEPHM} & {$22.5^{+0.1}_{-0.2}$} & {$67.0^{+4.4}_{-4.4}$} & {$0.24^{+0.04}_{-0.03}$} & {$54.2^{+4.6}_{-4.9}$} & {$12.82^{+1.08}_{-0.85}$} & {$0.33^{+0.06}_{-0.07}$} & {$0.45^{+0.15}_{-0.15}$} & {$0.51^{+0.17}_{-0.22}$} & {$1.11^{+1.35}_{-0.42}$}\\
     & {\tiny \IMRPhenomXPNR} & {$22.4^{+0.2}_{-0.2}$} & {$64.8^{+4.2}_{-3.6}$} & {$0.26^{+0.05}_{-0.04}$} & {$51.6^{+4.7}_{-4.2}$} & {$13.2^{+1.4}_{-1.3}$} & {$0.31^{+0.07}_{-0.07}$} & {$0.31^{+0.13}_{-0.11}$} & {$0.46^{+0.20}_{-0.21}$} & {$1.17^{+1.23}_{-0.46}$}\\
    \hline
    \rowcolor{lightgray}
    $\mathrm{GW250711\_032725}$ & {\tiny \IMRPhenomXPHMST} & {$8.4^{+0.7}_{-0.7}$} & {$110^{+43}_{-24}$} & {$0.33^{+0.49}_{-0.17}$} & {$81^{+45}_{-27}$} & {$27^{+23}_{-12}$} & {$0.13^{+0.40}_{-0.36}$} & {$0.58^{+0.31}_{-0.43}$} & {$4.6^{+5.0}_{-2.4}$} & {$1.65^{+1.09}_{-1.20}$}\\
    \rowcolor{lightgray}
    (\INSTRUMENTS{GW250711_032725}) & {\tiny \SEOBNRFIVEPHM} & {$8.2^{+0.5}_{-0.6}$} & {$104^{+27}_{-20}$} & {$0.42^{+0.47}_{-0.23}$} & {$72^{+27}_{-22}$} & {$30^{+22}_{-12}$} & {$0.07^{+0.29}_{-0.33}$} & {$0.51^{+0.38}_{-0.41}$} & {$5.9^{+5.2}_{-3.2}$} & {$1.66^{+1.16}_{-1.31}$}\\
    \rowcolor{lightgray}
     & {\tiny \IMRPhenomXPNR} & {$8.3^{+0.6}_{-0.7}$} & {$105^{+29}_{-20}$} & {$0.39^{+0.48}_{-0.21}$} & {$75^{+28}_{-24}$} & {$29^{+21}_{-13}$} & {$0.07^{+0.29}_{-0.29}$} & {$0.45^{+0.42}_{-0.34}$} & {$5.0^{+5.0}_{-2.7}$} & {$1.60^{+1.16}_{-1.20}$}\\
    \hline
    $\mathrm{GW250727\_180329}$ & {\tiny \IMRPhenomXPHMST} & {$14.5^{+0.2}_{-0.4}$} & {$57.7^{+7.6}_{-6.1}$} & {$0.58^{+0.36}_{-0.28}$} & {$36.1^{+12.1}_{-7.5}$} & {$20.5^{+8.7}_{-6.2}$} & {$0.09^{+0.16}_{-0.16}$} & {$0.34^{+0.42}_{-0.26}$} & {$2.25^{+0.69}_{-1.12}$} & {$2.21^{+0.75}_{-1.89}$}\\
    (\INSTRUMENTS{GW250727_180329}) & {\tiny \SURSEVENDQFOUR} & {$14.7^{+0.3}_{-0.4}$} & {$57.7^{+8.1}_{-5.7}$} & {$0.54^{+0.38}_{-0.25}$} & {$36.9^{+13.1}_{-8.0}$} & {$19.6^{+8.7}_{-5.3}$} & {$0.10^{+0.16}_{-0.16}$} & {$0.57^{+0.34}_{-0.41}$} & {$2.37^{+0.60}_{-1.07}$} & {$2.44^{+0.51}_{-2.12}$}\\
     & {\tiny \SEOBNRFIVEPHM} & {$14.6^{+0.3}_{-0.4}$} & {$57.4^{+7.8}_{-5.7}$} & {$0.61^{+0.33}_{-0.29}$} & {$35.3^{+11.8}_{-6.8}$} & {$21.3^{+7.8}_{-6.0}$} & {$0.11^{+0.17}_{-0.18}$} & {$0.56^{+0.34}_{-0.40}$} & {$2.34^{+0.65}_{-1.06}$} & {$2.33^{+0.59}_{-1.91}$}\\
     & {\tiny \IMRPhenomXPNR} & {$14.6^{+0.3}_{-0.4}$} & {$57.2^{+7.6}_{-5.7}$} & {$0.51^{+0.39}_{-0.24}$} & {$37.4^{+12.2}_{-8.5}$} & {$18.8^{+8.7}_{-5.4}$} & {$0.05^{+0.16}_{-0.16}$} & {$0.42^{+0.44}_{-0.32}$} & {$2.26^{+0.59}_{-1.00}$} & {$2.32^{+0.64}_{-2.07}$}\\
    \hline
    \rowcolor{lightgray}
    $\mathrm{GW251018\_152547}$ & {\tiny \IMRPhenomXPHMST} & {$11.6^{+0.3}_{-0.4}$} & {$101^{+23}_{-15}$} & {$0.51^{+0.36}_{-0.25}$} & {$68^{+17}_{-17}$} & {$34^{+18}_{-14}$} & {$0.31^{+0.22}_{-0.27}$} & {$0.47^{+0.34}_{-0.33}$} & {$4.8^{+3.0}_{-2.2}$} & {$2.13^{+0.67}_{-1.68}$}\\
    \rowcolor{lightgray}
    (\INSTRUMENTS{GW251018_152547}) & {\tiny \SURSEVENDQFOUR} & {$11.7^{+0.3}_{-0.5}$} & {$104^{+22}_{-17}$} & {$0.53^{+0.33}_{-0.23}$} & {$68^{+17}_{-17}$} & {$36^{+15}_{-12}$} & {$0.37^{+0.20}_{-0.27}$} & {$0.50^{+0.31}_{-0.33}$} & {$4.9^{+2.6}_{-2.2}$} & {$2.24^{+0.55}_{-1.78}$}\\
    \rowcolor{lightgray}
     & {\tiny \SEOBNRFIVEPHM} & {$11.8^{+0.4}_{-0.5}$} & {$106^{+21}_{-17}$} & {$0.51^{+0.32}_{-0.20}$} & {$70^{+18}_{-17}$} & {$36^{+14}_{-11}$} & {$0.40^{+0.21}_{-0.26}$} & {$0.54^{+0.27}_{-0.33}$} & {$5.3^{+2.7}_{-2.5}$} & {$2.22^{+0.54}_{-1.68}$}\\
    \rowcolor{lightgray}
     & {\tiny \IMRPhenomXPNR} & {$11.6^{+0.4}_{-0.5}$} & {$103^{+21}_{-16}$} & {$0.50^{+0.36}_{-0.20}$} & {$69^{+16}_{-18}$} & {$34^{+16}_{-12}$} & {$0.30^{+0.20}_{-0.26}$} & {$0.50^{+0.34}_{-0.34}$} & {$4.7^{+2.6}_{-2.1}$} & {$2.18^{+0.60}_{-1.75}$}\\
    \enddata
    \tablecomments{Values are given for a subset of the \ac{GW} event candidates from \ac{O4c} with \ac{FAR} $< 1 \, \mathrm{yr}^{-1}$ which exceed any one waveform-systematics threshold in one parameter. The columns show network \ac{SNR}, total source mass $M$, mass ratio $q$, component source masses $m_1$ and $m_2$, effective inspiral spin $\chi_{\mathrm{eff}}$, precession spin $\chi_{\mathrm{p}}$, the luminosity distance $D_{\mathrm{L}}$ and the inclination $\theta_{\rm JN}$. Results are shown for different waveform models. The detectors included in the parameter-estimation analyses are listed below the event name.}
\end{deluxetable*}
}
\end{wf_sys_table}

One possible source of systematic uncertainty in our inferences is signal content that may be absent from our default \ac{CBC} models. 
A method for testing for any missing signal content, or even to discover unexpected phenomena, is to estimate the overlap between the modeled reconstructions of our \ac{GW} signals and the minimally modeled waveform reconstructions~\citep{GWTC:Methods}.
We test for missing signal content by selecting a subset of our \ac{O4c} \ac{GW} candidates and comparing their signal waveforms generated with the \IMRPhenomXPHMST{} waveform~\citep{2021PhRvD.103j4056P,2025PhRvD.111j4019C} using the inferred source parameters to reconstructions made with minimal assumptions about the waveform morphology. 
We select 22 candidates using criteria to optimize performance of the minimally modeled reconstruction methods~\citep{GWTC:Methods}. We also include the single-detector event \FULLNAME{GW250701_231746}{}, one of the six events discussed above.

To assess the statistical significance of the overlap between these reconstructions, we perform systematic injection studies~\citep{2019PhRvX...9c1040A,2019PhRvD.100d2003S,2020PhRvD.102f4056G,2021PhRvX..11b1053A,2022PhRvD.105d4020J}.
We inject simulated signals with parameters drawn from the posterior distributions obtained with the \IMRPhenomXPHMST{} waveform model~\citep{GWTC:Methods} into nearby detector data not overlapping the candidate time. These off-source waveforms are then reconstructed using minimally modeled methods. By comparing the overlaps between the on-source reconstruction of the actual candidate and the distribution of off-source overlaps, we compute a $p$-value indicating the fraction of off-source overlaps smaller than or equal to the on-source overlap. {The test is not conceived to detect if some specific aspect of the model waveform is right or wrong, but rather to detect generic discrepancies between the modeled reconstructions and the corresponding minimally-modeled reconstructions. Any such discrepancy would be signaled by abnormally low $p$-values.}
We do not report the $p$-values here, as explained in \citet{GWTC:Methods}.

\begin{figure*}
    \centering
    \includegraphics[width=0.92\textwidth]{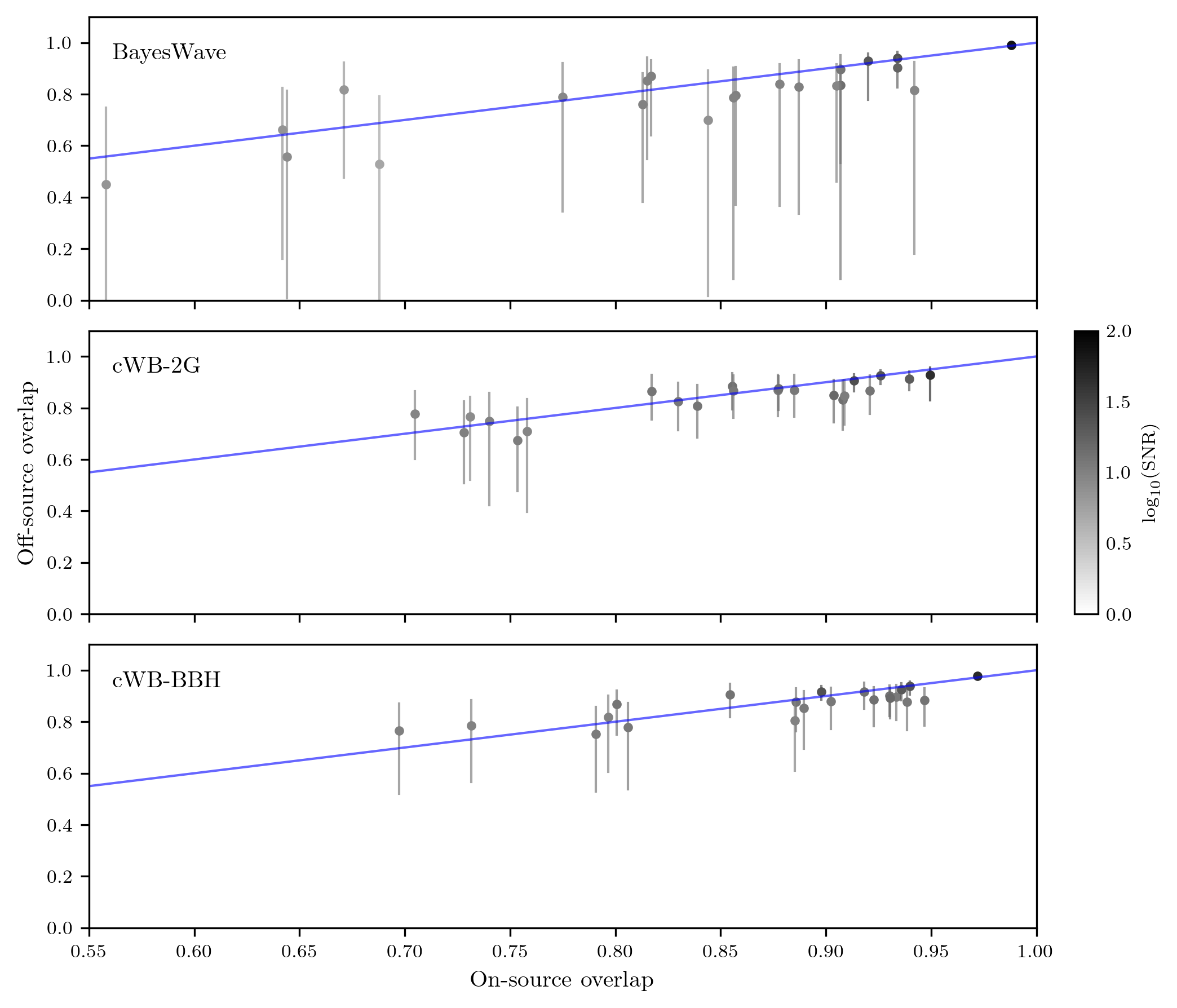}
    \caption{\label{fig:WCT}  A comparison between the on-source and off-source overlaps (with 90\% confidence intervals) 
      reconstructions for three different minimally modeled pipelines, \BAYESWAVE, \CWBTWOG, and
      \CWBBBH where the \IMRPhenomXPHMST{} waveform
      was used in parameter estimation, the network \ac{SNR} was greater than 10, and the redshifted chirp mass
       $(1+z) \mchirp > 15 \Msun$.
      The data points and their uncertainties are drawn with a gray level corresponding to the network SNR detected by each pipeline; the gray scale is non linear to fit the large dynamic range of SNR values. The blue line denotes equal overlap between the on- and off-source reconstructions, indicating that there is no significant difference between the two. This figure only includes the two- and three-detector events, the single-detector event \FULLNAME{GW250701_231746}{} is not shown.} 
\end{figure*}

We use three methods for reconstructing the signals with minimal assumptions about their morphology: \BAYESWAVE~\citep{2015CQGra..32m5012C,2015PhRvD..91h4034L,2021PhRvD.103d4006C,2024PhRvD.109f4040G} and \CWBTWOG~\citep{2016PhRvD..93d2004K,2021SoftX..1400678D}, which are designed for generic \ac{GW} transients, and \CWBBBH~\citep{2022arXiv220101096K}, which is optimized specifically for \ac{CBC} signals.
The results, summarized in Table~\ref{tab:WCTevents} and shown in Figure~\ref{fig:WCT}, show no statistically significant deviations between the on-source and off-source reconstructions across all three methods. 

\begin{wct_table}
{\scriptsize
\startlongtable
\begin{deluxetable*}{l cccc cccc cccc}
\tablecolumns{\textwidth}

\tablewidth{0pt}
\tablecaption{\label{tab:WCTevents} Results of the minimally-modeled waveform consistency tests, comparing on-source and off-source overlaps.}
\tablehead{
 & \multicolumn{4}{c}{{\BAYESWAVE}} & \multicolumn{4}{c}{{\CWBTWOG}} & \multicolumn{4}{c}{{\CWBBBH}} \\ 
\cmidrule(lr){2-5} \cmidrule(lr){6-9} \cmidrule(lr){10-13} \\ 
Candidate & On-source & Off-source & SNR & IFOs & On-source & Off-source & SNR & IFOs & On-source & Off-source & SNR & IFOs \\ }
\startdata
\rowcolor{white}
\FULLNAME{GW250204_055259}& $0.64$ & $0.56^{+0.25}_{-0.55}$  & 8.00 &  HLV & $0.75$ & $0.67^{+0.13}_{-0.20}$  & 10.70 &  HLV & $0.81$ & $0.78^{+0.09}_{-0.24}$  & 11.88 &  HL \\
\rowcolor{lightgray}
\FULLNAME{GW250207_115645}& $0.99$ & $0.99^{+0.00}_{-0.01}$  & 70.40 &  HLV & $0.95$ & $0.93^{+0.03}_{-0.10}$  & 43.90 &  LV & $0.97$ & $0.98^{+0.01}_{-0.01}$  & 49.06 &  LV \\
\rowcolor{white}
\FULLNAME{GW250226_224838}& $0.84$ & $0.70^{+0.19}_{-0.68}$  & 7.43 &  HL & $0.91$ & $0.85^{+0.06}_{-0.11}$  & 10.60 &  HL & $0.89$ & $0.85^{+0.07}_{-0.16}$  & 11.21 &  HL \\
\rowcolor{lightgray}
\FULLNAME{GW250227_001245}& $0.67$ & $0.82^{+0.10}_{-0.34}$  & 6.76 &  HLV & $0.74$ & $0.75^{+0.11}_{-0.33}$  & 9.70 &  HLV & $0.80$ & $0.82^{+0.08}_{-0.21}$  & 9.86 &  HL \\
\rowcolor{white}
\FULLNAME{GW250331_013448}& $0.93$ & $0.94^{+0.03}_{-0.05}$  & 23.36 &  HLV & $0.91$ & $0.91^{+0.02}_{-0.04}$  & 24.10 &  HLV & $0.90$ & $0.92^{+0.02}_{-0.03}$  & 23.28 &  HL \\
\rowcolor{lightgray}
\FULLNAME{GW250701_231746}*& $0.94$ & $0.92^{+0.03}_{-0.10}$  & 21.48 &  L & $0.93$ & $0.93^{+0.02}_{-0.04}$  & 23.10 &  L & -- & -- & -- & -- \\
\rowcolor{white}
\FULLNAME{GW250726_082815}& $0.82$ & $0.87^{+0.06}_{-0.23}$  & 10.20 &  HLV & $0.88$ & $0.87^{+0.06}_{-0.10}$  & 11.80 &  HLV & $0.93$ & $0.90^{+0.05}_{-0.09}$  & 11.47 &  HL \\
\rowcolor{lightgray}
\FULLNAME{GW250727_180329}& $0.91$ & $0.84^{+0.08}_{-0.30}$  & 13.84 &  HLV & $0.90$ & $0.85^{+0.06}_{-0.10}$  & 15.50 &  HLV & $0.93$ & $0.89^{+0.04}_{-0.08}$  & 15.77 &  HL \\
\rowcolor{white}
\FULLNAME{GW250727_200148}& $0.82$ & $0.85^{+0.09}_{-0.30}$  & 10.09 &  HLV & $0.73$ & $0.77^{+0.08}_{-0.25}$  & 8.30 &  HLV & $0.89$ & $0.80^{+0.08}_{-0.20}$  & 9.88 &  HL \\
\rowcolor{lightgray}
\FULLNAME{GW250813_021200}& $0.92$ & $0.93^{+0.03}_{-0.15}$  & 20.92 &  HLV & $0.93$ & $0.93^{+0.02}_{-0.03}$  & 22.50 &  HLV & $0.94$ & $0.94^{+0.02}_{-0.03}$  & 22.13 &  HL \\
\rowcolor{white}
\FULLNAME{GW250827_012757}& $0.86$ & $0.79^{+0.12}_{-0.70}$  & 9.87 &  HLV & $0.83$ & $0.82^{+0.07}_{-0.11}$  & 11.70 &  HLV & $0.94$ & $0.88^{+0.05}_{-0.11}$  & 12.02 &  HL \\
\rowcolor{lightgray}
\FULLNAME{GW250830_032709}& $0.78$ & $0.79^{+0.13}_{-0.44}$  & 8.95 &  HL & $0.88$ & $0.87^{+0.06}_{-0.10}$  & 11.10 &  HL & $0.90$ & $0.88^{+0.05}_{-0.11}$  & 11.91 &  HL \\
\rowcolor{white}
\FULLNAME{GW250904_033307}& $0.69$ & $0.53^{+0.26}_{-0.53}$  & 5.20 &  HLV & $0.76$ & $0.71^{+0.12}_{-0.31}$  & 9.50 &  HLV & $0.73$ & $0.78^{+0.10}_{-0.22}$  & 9.89 &  HL \\
\rowcolor{lightgray}
\FULLNAME{GW250904_102208}& $0.86$ & $0.80^{+0.11}_{-0.43}$  & 10.19 &  HLV & $0.91$ & $0.83^{+0.07}_{-0.12}$  & 13.30 &  HLV & $0.92$ & $0.89^{+0.05}_{-0.10}$  & 13.38 &  HL \\
\rowcolor{white}
\FULLNAME{GW250904_134952}& $0.64$ & $0.66^{+0.16}_{-0.50}$  & 7.04 &  HL & $0.70$ & $0.78^{+0.09}_{-0.18}$  & 9.30 &  HL & $0.70$ & $0.76^{+0.10}_{-0.24}$  & 10.03 &  HL \\
\rowcolor{lightgray}
\FULLNAME{GW250912_064008}& $0.89$ & $0.83^{+0.10}_{-0.49}$  & 10.23 &  LV & $0.86$ & $0.87^{+0.06}_{-0.10}$  & 11.70 &  LV & $0.89$ & $0.88^{+0.05}_{-0.11}$  & 12.33 &  LV \\
\rowcolor{white}
\FULLNAME{GW251013_024414}& $0.94$ & $0.82^{+0.11}_{-0.64}$  & 9.15 &  HLV & $0.82$ & $0.86^{+0.06}_{-0.11}$  & 12.50 &  HLV & $0.85$ & $0.90^{+0.04}_{-0.09}$  & 12.98 &  HL \\
\rowcolor{lightgray}
\FULLNAME{GW251018_152547}& $0.88$ & $0.84^{+0.08}_{-0.47}$  & 9.82 &  HLV & $0.92$ & $0.87^{+0.06}_{-0.09}$  & 12.40 &  HLV & $0.93$ & $0.90^{+0.04}_{-0.08}$  & 12.63 &  HL \\
\rowcolor{white}
\FULLNAME{GW251031_185915}& $0.91$ & $0.90^{+0.05}_{-0.81}$  & 12.18 &  HLV & $0.86$ & $0.89^{+0.05}_{-0.09}$  & 13.30 &  HLV & $0.92$ & $0.92^{+0.03}_{-0.07}$  & 13.51 &  HL \\
\rowcolor{lightgray}
\FULLNAME{GW251103_220526}& $0.56$ & $0.45^{+0.30}_{-0.45}$  & 7.20 &  HLV & $0.73$ & $0.70^{+0.12}_{-0.20}$  & 10.30 &  HLV & $0.79$ & $0.75^{+0.11}_{-0.22}$  & 11.14 &  HL \\
\rowcolor{white}
\FULLNAME{GW251105_125919}& $0.81$ & $0.76^{+0.12}_{-0.38}$  & 9.85 &  HLV & $0.84$ & $0.81^{+0.08}_{-0.12}$  & 12.10 &  HLV & $0.80$ & $0.87^{+0.05}_{-0.12}$  & 12.41 &  HL \\
\rowcolor{lightgray}
\FULLNAME{GW251116_232221}& $0.93$ & $0.90^{+0.04}_{-0.08}$  & 16.89 &  HL & $0.94$ & $0.91^{+0.03}_{-0.04}$  & 19.30 &  HL & $0.94$ & $0.93^{+0.02}_{-0.04}$  & 19.97 &  HL \\
\rowcolor{white}
\FULLNAME{GW251117_213833}& $0.90$ & $0.83^{+0.08}_{-0.37}$  & 9.52 &  HL & $0.88$ & $0.88^{+0.05}_{-0.08}$  & 13.60 &  HL & $0.95$ & $0.88^{+0.05}_{-0.10}$  & 13.08 &  HL \\
\enddata
\tablecomments{The three minimally-modeled waveform reconstruction methods used were \BAYESWAVE, \CWBTWOG (both designed for generic gravitational-wave bursts), and \CWBBBH (specifically optimized for CBC signals with tailored frequency bands and time--frequency resolutions). The on-source and off-source overlaps are computed using the whitened data, and the off-source overlaps are summarized by their median and 90\% intervals; for the off-source injections we use samples drawn from the posterior distribution obtained with the \IMRPhenomXPHMST{} waveform model. The SNR is the network SNR of the event reconstructed by each minimally modeled method, and IFOs indicates which interferometers were used in the minimally modeled analysis. The single-detector event \FULLNAME{GW250701_231746} is highlighted with an asterisk.}\end{deluxetable*}
}

\end{wct_table}

Because of their differences, due at least in part to the different detector networks used in their processing, the tests carried out by the three pipelines can be considered to be independent studies~\citep{GWTC:Methods}. Both \CWBBBH and \CWBTWOG recovered between around 1250 and 5100 waveforms drawn from the posterior distributions and injected into actual background noise, while \BAYESWAVE recovered from 320 to 400 waveforms, and this accounts for the different error bars in Figure~\ref{fig:WCT} (in this context, an injection is considered recovered if the pipeline returns an overlap above a low minimum threshold).  The interferometer networks used by \CWBBBH and \CWBTWOG sometimes differ: while \CWBTWOG uses three detectors whenever possible, the version of \CWBBBH used to produce the results in this catalog is limited to two detectors.  Taken together, these studies based on minimally-modeled pipelines show that there is as yet no strong evidence for missing signal content in our models.

\section{Conclusion}\label{sec:conclusion}

We present \gwtc[\thisgwtcversion{}] containing \TOTALEVENTSNOTVETOED{}
\ac{CBC} events with \pastro $\geq 0.5$ and which have  passed further event-validation checks.
With these criteria, this version of the catalog adds \ALLABOVEPASTROTHRESHTRIGGERSNOTVETOED{} \ac{GW} candidates from the \ac{O4c} data, most of which are consistent with \ac{BBH} signals (Tables~\ref{tab:sourceproperties} and \ref{tab:pastro_table}), to the cumulative catalog of events, further expanding the census of \acp{CBC}
from GWTC-5.0~\citep{2026arXiv260527225T}.
For high-significance candidates with \ac{FAR} $< \qty{1}{\yr^{-1}}$,
we also estimate the source properties.
Some particularly notable candidates are:
\FULLNAME{\networkoptimalsnrmost}~\citep{2026PhRvL.137g1401A}, the second highest \SNR observed to date; \FULLNAME{\skyarealeast}, the best localized \ac{GW} source observed to date;  and \FULLNAME{GW250701_231746}, whose source is an unequal-mass \ac{BBH} with a well-measured, non-zero effective inspiral spin $\chieff$ that also shows evidence of precession.

Additional results related to candidates in the catalog are
interpreted in other papers of the \gwtc[\thisgwtcversion{}] focus
issue~\citep{focusissue}. 
This includes inferring the mass and spin distributions of the \acp{CBC} we have
observed~\citep{GWTC:AstroDist}, testing general relativity in the strong-field
regime~\citep{GWTC:TGR}, providing independent
measures of local cosmology~\citep{GWTC:Cosmology}, and searching for
gravitationally lensed counterparts to our candidates~\citep{GWTC:Lensing}.

The data products associated with the results described here, as well as a larger list of candidates satisfying the weaker selection criterion with a \printFAR{2} and
the underlying strain data are publicly available through \ac{GWOSC} and are
described in detail in~\cite{OpenData}.
Past releases of the public strain data have led to additional \ac{GW}
candidates~\citep{2019ApJ...872..195N,2020PhRvD.101h3030V,2019PhRvD.100b3011V,2021PhRvD.104f3030Z,2019PhRvD.100b3007Z,2019ApJ...878L..17M,2020ApJ...891..123N,2021ApJ...922...76N,2023ApJ...946...59N,2022PhRvD.106d3009O,2024PhRvD.110d3036K,2025PhRvD.111b3054M,2025MLS&T...6a5054K,2024APS..APRH13002W},
and the data products have enabled numerous studies probing the nature of
individual detections, population properties, and other astrophysical inferences.

The data-taking period reported here ended on \OfourCEndDate\ and concluded the \acl{O4}.
Regarding the next data taking, \ac{LVK} plan an interim observing run, designated \acl{IR1}, whose details can be found and will be regularly updated in~\citet{observing_plan}.  
Furthermore, in the coming years, the \ac{LVK} network is expected to undergo additional upgrades to further improve its sensitivity \citep{KAGRA:2013rdx}, leading to better constrained uncertainties on the binary population~\citep{GWTC:AstroDist} and cosmological~\citep{GWTC:Cosmology} properties, more stringent constraints on tests of general relativity~\citep{GWTC:TGR} and searches for gravitational lensing~\citep{GWTC:Lensing}, as well as the long-awaited next multimessenger observations since GW170817~\citep{2017PhRvL.119p1101A}.
Future \ac{GW} transients could include not only novel \ac{CBC} sources, such as subsolar-mass compact binaries~\citep{2018PhRvL.121w1103A,2019PhRvL.123p1102A,2022PhRvL.129f1104A,2023MNRAS.524.5984L,2026arXiv260505444T,2026arXiv261020276T,2026PhRvD.114d3030K,2026arXiv261019329K,2021PhRvL.126b1103N,2021ApJ...915...54N,2021arXiv210511449P} or other exotica, but also new classes of \ac{GW} transients such as supernovae~\citep{2021ApJ...921...80A}, cosmic strings~\citep{2021PhRvL.126x1102A}, and bursts of unknown origin~\citep{2025PhRvD.112j2005A, 2021PhRvD.104l2004A}.
We additionally anticipate detections of gravitationally lensed \ac{GW} signals~\citep{GWTC:Lensing} as well as long-lived \ac{GW} signals from rapidly rotating \ac{NS}s~\citep{2025PhRvD.112j2005A, 2022ApJ...932..133A} and the stochastic background~\citep{2021PhRvD.104b2004A,2021PhRvD.104b2005A} of the Universe.
As the detectors improve in sensitivity, we therefore expect to continue to deepen our understanding of the Universe.

\section*{Data availability}
All strain data analysed as part of \gwtc[\thisgwtcversion] are publicly available through \ac{GWOSC}.
The details of this data release and information about the digital version of the \gwtc{} are described in detail in~\citet{OpenData}.
We also provide data releases of the search pipeline results and initial source localization; see \citet{GWTC-6.0:Search} for \thisgwtc{}, as well as parameter-estimation samples; see \citet{GWTC-6.0:PE_part1, GWTC-6.0:PE_part2} for \thisgwtc{}. Additionally, data for the glitch modelling~\citep{GWTC-6.0:Deglitch}, and data-quality products~\citep{GWTC-6.0:DQ} are included as part of this release.
Finally, the search sensitivity estimates are also publicly available \citep{ligo_scientific_collaboration_2026_19500064, ligo_scientific_collaboration_2026_19500052}.

\section*{Acknowledgements}
This material is based upon work supported by NSF's LIGO Laboratory, which is a
major facility fully funded by the National Science Foundation.
The authors also gratefully acknowledge the support of
the Science and Technology Facilities Council (STFC) of the
United Kingdom, the Max-Planck-Society (MPS), and the State of
Niedersachsen/Germany for support of the construction of Advanced LIGO 
and construction and operation of the GEO\,600 detector. 
Additional support for Advanced LIGO was provided by the Australian Research Council.
The authors gratefully acknowledge the Italian Istituto Nazionale di Fisica Nucleare (INFN),  
the French Centre National de la Recherche Scientifique (CNRS) and
the Netherlands Organization for Scientific Research (NWO)
for the construction and operation of the Virgo detector
and the creation and support  of the EGO consortium. 
The authors also gratefully acknowledge research support from these agencies as well as by 
the Council of Scientific and Industrial Research of India, 
the Department of Science and Technology, India,
the Science \& Engineering Research Board (SERB), India,
the Ministry of Human Resource Development, India,
the Spanish Agencia Estatal de Investigaci\'on (AEI),
the Spanish Ministerio de Ciencia, Innovaci\'on y Universidades,
the European Union NextGenerationEU/PRTR (PRTR-C17.I1),
the ICSC - Centro Nazionale di Ricerca in High Performance Computing, Big Data
and Quantum Computing, funded by the European Union NextGenerationEU,
the Comunitat Auton\`oma de les Illes Balears through the Conselleria d'Educaci\'o i Universitats,
the Conselleria d'Innovaci\'o, Universitats, Ci\`encia i Societat Digital de la Generalitat Valenciana and
the CERCA Programme Generalitat de Catalunya, Spain,
the Polish National Agency for Academic Exchange,
the National Science Centre of Poland and the European Union - European Regional
Development Fund;
the Foundation for Polish Science (FNP),
the Polish Ministry of Science and Higher Education,
the Swiss National Science Foundation (SNSF),
the Russian Science Foundation,
the European Commission,
the European Social Funds (ESF),
the European Regional Development Funds (ERDF),
the Royal Society, 
the Scottish Funding Council, 
the Scottish Universities Physics Alliance, 
the Hungarian Scientific Research Fund (OTKA),
the French Lyon Institute of Origins (LIO),
the Belgian Fonds de la Recherche Scientifique (FRS-FNRS), 
Actions de Recherche Concert\'ees (ARC) and
Fonds Wetenschappelijk Onderzoek - Vlaanderen (FWO), Belgium,
the Paris \^{I}le-de-France Region, 
the National Research, Development and Innovation Office of Hungary (NKFIH), 
the National Research Foundation of Korea,
the Natural Sciences and Engineering Research Council of Canada (NSERC),
the Canadian Foundation for Innovation (CFI),
the Brazilian Ministry of Science, Technology, and Innovations,
the International Center for Theoretical Physics South American Institute for Fundamental Research (ICTP-SAIFR), 
the Research Grants Council of Hong Kong,
the National Natural Science Foundation of China (NSFC),
the Israel Science Foundation (ISF),
the US-Israel Binational Science Fund (BSF),
the Leverhulme Trust, 
the Research Corporation,
the National Science and Technology Council (NSTC), Taiwan,
the United States Department of Energy,
and
the Kavli Foundation.
The authors gratefully acknowledge the support of the NSF, STFC, INFN and CNRS for provision of computational resources.

This work was supported by MEXT,
the JSPS Leading-edge Research Infrastructure Program,
JSPS Grant-in-Aid for Specially Promoted Research 26000005,
JSPS Grant-in-Aid for Scientific Research on Innovative Areas 2402: 24103006,
24103005, and 2905: JP17H06358, JP17H06361 and JP17H06364,
JSPS Core-to-Core Program A.\ Advanced Research Networks,
JSPS Grants-in-Aid for Scientific Research (S) 17H06133, 20H05639 and 26K21721,
JSPS Grant-in-Aid for Transformative Research Areas (A) 26A204: JP26H00407,
the joint research program of the Institute for Cosmic Ray Research,
University of Tokyo,
the National Research Foundation (NRF),
the Computing Infrastructure Project of the Global Science experimental Data hub
Center (GSDC) at KISTI,
the Korea Astronomy and Space Science Institute (KASI),
the Ministry of Science and ICT (MSIT) in Korea,
Academia Sinica (AS),
the AS Grid Center (ASGC) and the National Science and Technology Council (NSTC)
in Taiwan under grants including the Science Vanguard Research Program,
the Advanced Technology Center (ATC) of NAOJ, 
the Mechanical Engineering Center of KEK
and Vietnam National Foundation for Science and Technology Development 
(NAFOSTED) 103.01-2025.147.

Additional acknowledgements for support of individual authors may be found in the following document: \\
\texttt{https://dcc.ligo.org/LIGO-M2300033/public}.
For the purpose of open access, the authors have applied a Creative Commons Attribution (CC BY)
license to any Author Accepted Manuscript version arising.
We request that citations to this article use `A. G. Abac {\it et al.} (LIGO-Virgo-KAGRA Collaboration), ...' or similar phrasing, depending on journal convention.

\software{Calibration of the \ac{LIGO} strain data was performed with a \GSTLAL{}-based
calibration software pipeline~\citep{2018CQGra..35i5015V}.
Calibration of the Virgo strain data was performed with the Virgo calibration software pipeline~\citep{2026arXiv260719273V}.
Data-quality products and event-validation results were computed using the 
\soft{BRiSTOL}{}~\citep{2024arXiv240115392D},
\soft{DMT}{}~\citep{DMTdocumentation},
\soft{DQRBuild}{}~\citep{2026CQGra..43t5023D},
\soft{DQSEGDB}{}~\citep{2021SoftX..1400677F},
\soft{Glitchfind}{}~\citep{2023CQGra..40c5008V},
\soft{GSpyNetTree}{}~\citep{2024CQGra..41h5007A},
\soft{gwdetchar}{}~\citep{gwdetchar-software},
\soft{hveto}{}~\citep{2011CQGra..28w5005S},
\soft{iDQ}{}~\citep{Essick:2020qpo},
\soft{LigoDV-web}{}~\citep{2017A&C....18...27A},
\soft{OmegaOverlap}{}~\citep{2017A&C....18...27A},
\soft{Omicron}{}~\citep{2020SoftX..1200620R},
\soft{PEMcheck}{}~\citep{2024CQGra..41n5003H},
\soft{PythonVirgoTools}{}~\citep{pythonvirgotools}
\soft{Stationarity}{}~\citep{2020CQGra..37u5014M}, and
\soft{Virgo DQR}{}~\citep{2023CQGra..40r5005F} software packages and contributing
software tools.  Analyses in this catalog relied upon the \LALSUITE{} software
library~\citep{lalsuite, 2020SoftX..1200634W}.  The detection of the signals and subsequent
significance evaluations in this catalog were performed with the
\GSTLAL{}-based inspiral software
pipeline~\citep{2017PhRvD..95d2001M,2019arXiv190108580S,2020PhRvD.101b2003H,2021SoftX..1400680C},
with the \MBTA{} pipeline~\citep{2016CQGra..33q5012A,2021CQGra..38i5004A}, and with the
\PYCBC{}~\citep{2016CQGra..33u5004U,2017ApJ...849..118N,2020PhRvD.102b2004D} and the
\CWB{}~\citep{2004CQGra..21S1819K,2011PhRvD..83j2001K,2016PhRvD..93d2004K} packages.
Estimates of the noise spectra and glitch models were obtained using
\BAYESWAVE{}~\citep{2015CQGra..32m5012C,2016PhRvD..94d4050L,2021PhRvD.103d4006C,2024PhRvD.109f4040G}.
Source-parameter estimation was performed
with the \BILBY{} library~\citep{2019ApJS..241...27A,2020MNRAS.499.3295R} using the
\DYNESTY{} nested sampling package~\citep{2020MNRAS.493.3132S}. 
\PESUMMARY{} was used to postprocess and collate parameter-estimation
results~\citep{2021SoftX..1500765H}.  The various stages of the parameter-estimation
analysis were managed with the \ASIMOV{} library~\citep{2023JOSS....8.4170W}.
Plots were prepared with \MATPLOTLIB{}~\citep{2007CSE.....9...90H},
\SEABORN{}~\citep{2021JOSS....6.3021W} and \GWPY{}~\citep{gwpy-software}.
\NUMPY{}~\citep{2020Natur.585..357H} and \SCIPY{}~\citep{2020NaMet..17..261V} were used
in the preparation of the manuscript.

}

\appendix

\section{Additional search results}\label{sec:additionalsearchresults}
We present the individual-detector \acp{SNR} for all \ac{O4c} candidates with a \printFAR[\yr^{-1}]{1} in Table~\ref{tab:snr_events}, extending the
information provided in Table~\ref{tab:events} and offering additional context
on the search pipeline responses to the signals observed in data from
individual detectors.

\startlongtable


In Table~\ref{tab:pastro_table} we provide the calculated probabilities that a
candidate comes from a \ac{BBH} ($p_\mathrm{BBH}$), an \ac{NSBH}
($p_\mathrm{NSBH}$), or a \ac{BNS} ($p_\mathrm{BNS}$) for some new candidates in
\gwtc[\thisgwtcversion{}] with the maximum $\pastro \geq 0.5$ and minimum \acp{FAR} $\geq
\qty{1}{\yr^{-1}}$ across pipelines. We only show systems where
$p_\mathrm{NSBH} + p_\mathrm{BNS} > 0.001$; the remaining marginal candidates
are consistent with \acp{BBH}.  \GSTLAL estimates the relative probabilities of
different astrophysical source types using the component masses of the matching
template, and the \ac{SNR} of the signal~\citep{2023arXiv230607190R}; \MBTA uses the chirp
mass and mass ratio of the identifying template~\citep{2022CQGra..39e5002A}, and \PYCBC
only uses the chirp mass, along with an estimate of the source luminosity
distance~\citep{2021ApJ...923..254D,Villa-Ortega:2022qdo}. Neglecting mass ratio
information can systematically impact the source
categorization~\citep{Villa-Ortega:2022qdo}. The full details of the \pastro
calculations are described in~\cite{GWTC:Methods}. There are no candidates with
\printFAR[\yr^{-1}]{1}, $\pastro \geq 0.5$, and $p_\mathrm{NSBH} +
p_\mathrm{BNS} > 0.001$.

\startlongtable
\begin{deluxetable*}{l c | cccc | cccc | cccc}
\tablecaption{\label{tab:pastro_table} Multicomponent $p_\mathrm{astro}$ for all
candidates with \ac{FAR} $\geq 1 \, \mathrm{yr}^{-1}$, \pastro $\geq 0.5$ and $p_\mathrm{BNS} +
p_\mathrm{NSBH}  > 0.001$.}
\tablehead{
 {Candidate} & {\CWBBBH} & \multicolumn{4}{c}{GstLAL} & \multicolumn{4}{c}{MBTA} & \multicolumn{4}{c}{PyCBC} \\
\cmidrule(lr){2-2} \cmidrule(lr){3-6} \cmidrule(lr){7-10} \cmidrule(lr){11-14}
 &  $\pastro{}$  & $\pbbh{}$ & $\pnsbh{}$ & $\pbns{}$ & $\pastro{}$  & $\pbbh{}$ & $\pnsbh{}$ & $\pbns{}$ & $\pastro{}$  & $\pbbh{}$ & $\pnsbh{}$ & $\pbns{}$ & $\pastro{}$}
\tablecolumns{14}
\tabletypesize{\footnotesize}
\startdata
\iftextonly
\else

 \FULLNAME{GW250206_212530} &
$ \CWBMEETSFARTHRESH{GW250206_212530} \CWBPASTRO{GW250206_212530}$ &
$ \GSTLALMEETSFARTHRESH{GW250206_212530} \GSTLALPBBH{GW250206_212530}$ &
$ \GSTLALMEETSFARTHRESH{GW250206_212530} \GSTLALPNSBH{GW250206_212530}$ &
$ \GSTLALMEETSFARTHRESH{GW250206_212530} \GSTLALPBNS{GW250206_212530}$ &
$ \GSTLALMEETSFARTHRESH{GW250206_212530} \GSTLALPASTRO{GW250206_212530}$ &
$ \MBTAMEETSFARTHRESH{GW250206_212530} \MBTAPBBH{GW250206_212530}$ &
$ \MBTAMEETSFARTHRESH{GW250206_212530} \MBTAPNSBH{GW250206_212530}$ &
$ \MBTAMEETSFARTHRESH{GW250206_212530} \MBTAPBNS{GW250206_212530}$ &
$ \MBTAMEETSFARTHRESH{GW250206_212530} \MBTAPASTRO{GW250206_212530}$ &
$ \PYCBCMEETSFARTHRESH{GW250206_212530} \PYCBCPBBH{GW250206_212530}$ &
$ \PYCBCMEETSFARTHRESH{GW250206_212530} \PYCBCPNSBH{GW250206_212530}$ &
$ \PYCBCMEETSFARTHRESH{GW250206_212530} \PYCBCPBNS{GW250206_212530}$ &
$ \PYCBCMEETSFARTHRESH{GW250206_212530} \PYCBCPASTRO{GW250206_212530}$\\
\rowcolor{lightgray}
 \FULLNAME{GW250804_005531} &
$ \CWBMEETSFARTHRESH{GW250804_005531} \CWBPASTRO{GW250804_005531}$ &
$ \GSTLALMEETSFARTHRESH{GW250804_005531} \GSTLALPBBH{GW250804_005531}$ &
$ \GSTLALMEETSFARTHRESH{GW250804_005531} \GSTLALPNSBH{GW250804_005531}$ &
$ \GSTLALMEETSFARTHRESH{GW250804_005531} \GSTLALPBNS{GW250804_005531}$ &
$ \GSTLALMEETSFARTHRESH{GW250804_005531} \GSTLALPASTRO{GW250804_005531}$ &
$ \MBTAMEETSFARTHRESH{GW250804_005531} \MBTAPBBH{GW250804_005531}$ &
$ \MBTAMEETSFARTHRESH{GW250804_005531} \MBTAPNSBH{GW250804_005531}$ &
$ \MBTAMEETSFARTHRESH{GW250804_005531} \MBTAPBNS{GW250804_005531}$ &
$ \MBTAMEETSFARTHRESH{GW250804_005531} \MBTAPASTRO{GW250804_005531}$ &
$ \PYCBCMEETSFARTHRESH{GW250804_005531} \PYCBCPBBH{GW250804_005531}$ &
$ \PYCBCMEETSFARTHRESH{GW250804_005531} \PYCBCPNSBH{GW250804_005531}$ &
$ \PYCBCMEETSFARTHRESH{GW250804_005531} \PYCBCPBNS{GW250804_005531}$ &
$ \PYCBCMEETSFARTHRESH{GW250804_005531} \PYCBCPASTRO{GW250804_005531}$

\fi
\enddata
\tablecomments{These candidates do not meet the criterion for
source property estimation. Entries in \emph{italics} indicate candidates that
were recovered with a \ac{FAR} $\geq 1 \, \mathrm{yr}^{-1}$ by a given analysis.
Dashes (--) indicate that a candidate was not found by an analysis. The
\ac{BBH}, \ac{BNS}, and \ac{NSBH} categories are defined by the masses of the
search template that recovered the candidate and are not necessarily indicative
of true astrophysical population.}
\end{deluxetable*}

\section{Glitch mitigation}
\label{sec:eventglitchmitigation}

When a glitch is identified around the time of a candidate, we carry out further procedures to
mitigate its impact on our inferences described in Section~4 of \citet{GWTC:Methods}.
For the candidates identified in \ac{O4c}, we can model and coherently subtract the glitch with the \BAYESWAVE 
algorithm~\citep{2015CQGra..32m5012C,2015PhRvD..91h4034L,2021PhRvD.103d4006C,2022PhRvD.106d2006H,GWTC:Methods}; integrate the 
parameter-estimation likelihood in a narrower frequency band to exclude the effect of the glitch by increasing the 
low-frequency cutoff $\flow$, or do both.
For cases where we applied \BAYESWAVE, Table~\ref{tab:glitch_sub} shows input parameters for the algorithm:
the reference trigger time of the \ac{CBC} candidate as determined by \ac{GW} search pipelines, and the bands in time and 
frequency space where the glitch is \emph{a priori} identified to have power.
For cases where we narrow the frequency band, we give the $\flow$ value used to set the lower bound; the upper bound $\fhi$ is the Nyquist frequency multiplied by a roll-off factor as described in \cite{GWTC:Methods}.

\startlongtable
\begin{deluxetable}{lccrrc}
  \tablecaption{\label{tab:glitch_sub}List of O4c candidates with FAR < $1\,{\rm yr}^{-1}$ for which glitch mitigation was performed.}
    \tablehead{
      \colhead{Candidate} & \colhead{GPS time [s]} & \colhead{Detector} & \colhead{Time window [s]} & \colhead{Frequency range [Hz]} & \colhead{$f_{\text{low}}$ [Hz]}
      }
    \startdata
    \iftextonly
    \else
    \FULLNAME{GW250208_112702}{} & -- & L & -- & -- & 30 \\
    \rowcolor{lightgray}
    \FULLNAME{GW250213_151127}{} & -- & L & -- & -- & 40 \\
    \FULLNAME{GW250304_014131}{} & -- & H & -- & -- & 30 \\
    \rowcolor{lightgray}
    \FULLNAME{GW250725_042050}{} & 1437452468.94 & L & $[0, 0.2]$ & [150, 200]& -- \\
    \FULLNAME{GW250810_142357}{} & -- & V & -- & -- & 30 \\
    \rowcolor{lightgray}
    \FULLNAME{GW250911_074639}{} & 1441612017.27 & H & $[-2.5, -2.2]$ & [20, 50]& -- \\
    \FULLNAME{GW251006_233717}{} & 1443829055.98 & V & $[0.6, 0.9]$ & [20, 500]& -- \\
    \rowcolor{lightgray}
    \FULLNAME{GW251108_103243}{} & 1446633181.58 & L & $[-1.7, -1.4]$ & [30, 100]& -- \\
    \fi
    \enddata
    \tablecomments{ For each candidate, we show the GPS time, and the interferometer(s) where glitch subtraction was applied (H, L, and V indicate LIGO Hanford, LIGO Livingston, and Virgo respectively).
  For candidates where glitch subtraction was performed using \BAYESWAVE, we provide the time and frequency windows used for subtraction.
  For candidates where the low-frequency cutoff $f_{\text{low}}$ was raised above the standard $20\,\rm{Hz}$ to excise contaminated data, we quote the cutoff used.}
\end{deluxetable}

\bibliography{}

\ifprintauthors
\allauthors
\fi
\end{document}